\documentclass[letterpaper,twocolumn,10pt]{article}
\usepackage{usenix2019_v3}
\usepackage{booktabs,xcolor,amsmath,graphicx}
\makeatletter\g@addto@macro\UrlBreaks{\do\/\do-\do\_\do.\do=\do?\do\&\do a\do e\do i\do o\do u\do n\do r\do s\do t}\makeatother
\expandafter\def\csname cv@blind.payload|audioseal_base|P1+A|fp\endcsname{3}
\expandafter\def\csname cvn@blind.payload|audioseal_base|P1+A|fp\endcsname{3}
\expandafter\def\csname cvd@blind.payload|audioseal_base|P1+A|fp\endcsname{5{,}559}
\expandafter\def\csname cv@blind.payload|audioseal_base|P1+A|tpr\endcsname{0}
\expandafter\def\csname cvn@blind.payload|audioseal_base|P1+A|tpr\endcsname{0}
\expandafter\def\csname cvd@blind.payload|audioseal_base|P1+A|tpr\endcsname{300}
\expandafter\def\csname cv@blind.payload|audioseal_base|P1|fp\endcsname{1}
\expandafter\def\csname cvn@blind.payload|audioseal_base|P1|fp\endcsname{1}
\expandafter\def\csname cvd@blind.payload|audioseal_base|P1|fp\endcsname{5{,}559}
\expandafter\def\csname cv@blind.payload|audioseal_base|P1|tpr\endcsname{0}
\expandafter\def\csname cvn@blind.payload|audioseal_base|P1|tpr\endcsname{0}
\expandafter\def\csname cvd@blind.payload|audioseal_base|P1|tpr\endcsname{300}
\expandafter\def\csname cv@blind.payload|audioseal_base|P2+A|fp\endcsname{4}
\expandafter\def\csname cvn@blind.payload|audioseal_base|P2+A|fp\endcsname{4}
\expandafter\def\csname cvd@blind.payload|audioseal_base|P2+A|fp\endcsname{5{,}559}
\expandafter\def\csname cv@blind.payload|audioseal_base|P2+A|tpr\endcsname{0}
\expandafter\def\csname cvn@blind.payload|audioseal_base|P2+A|tpr\endcsname{0}
\expandafter\def\csname cvd@blind.payload|audioseal_base|P2+A|tpr\endcsname{300}
\expandafter\def\csname cv@blind.payload|audioseal_base|P2|fp\endcsname{1}
\expandafter\def\csname cvn@blind.payload|audioseal_base|P2|fp\endcsname{1}
\expandafter\def\csname cvd@blind.payload|audioseal_base|P2|fp\endcsname{5{,}559}
\expandafter\def\csname cv@blind.payload|audioseal_base|P2|tpr\endcsname{0.18}
\expandafter\def\csname cvn@blind.payload|audioseal_base|P2|tpr\endcsname{54}
\expandafter\def\csname cvd@blind.payload|audioseal_base|P2|tpr\endcsname{300}
\expandafter\def\csname cv@blind.payload|audioseal_base|P3+A|fp\endcsname{0}
\expandafter\def\csname cvn@blind.payload|audioseal_base|P3+A|fp\endcsname{0}
\expandafter\def\csname cvd@blind.payload|audioseal_base|P3+A|fp\endcsname{5{,}559}
\expandafter\def\csname cv@blind.payload|audioseal_base|P3+A|tpr\endcsname{0}
\expandafter\def\csname cvn@blind.payload|audioseal_base|P3+A|tpr\endcsname{0}
\expandafter\def\csname cvd@blind.payload|audioseal_base|P3+A|tpr\endcsname{300}
\expandafter\def\csname cv@blind.payload|audioseal_base|P3|fp\endcsname{2}
\expandafter\def\csname cvn@blind.payload|audioseal_base|P3|fp\endcsname{2}
\expandafter\def\csname cvd@blind.payload|audioseal_base|P3|fp\endcsname{5{,}559}
\expandafter\def\csname cv@blind.payload|audioseal_base|P3|tpr\endcsname{0}
\expandafter\def\csname cvn@blind.payload|audioseal_base|P3|tpr\endcsname{0}
\expandafter\def\csname cvd@blind.payload|audioseal_base|P3|tpr\endcsname{300}
\expandafter\def\csname cv@blind.payload|audioseal_base|P4a+A|fp\endcsname{1}
\expandafter\def\csname cvn@blind.payload|audioseal_base|P4a+A|fp\endcsname{1}
\expandafter\def\csname cvd@blind.payload|audioseal_base|P4a+A|fp\endcsname{5{,}559}
\expandafter\def\csname cv@blind.payload|audioseal_base|P4a+A|tpr\endcsname{0}
\expandafter\def\csname cvn@blind.payload|audioseal_base|P4a+A|tpr\endcsname{0}
\expandafter\def\csname cvd@blind.payload|audioseal_base|P4a+A|tpr\endcsname{300}
\expandafter\def\csname cv@blind.payload|audioseal_base|P4a|fp\endcsname{1}
\expandafter\def\csname cvn@blind.payload|audioseal_base|P4a|fp\endcsname{1}
\expandafter\def\csname cvd@blind.payload|audioseal_base|P4a|fp\endcsname{5{,}559}
\expandafter\def\csname cv@blind.payload|audioseal_base|P4a|tpr\endcsname{0}
\expandafter\def\csname cvn@blind.payload|audioseal_base|P4a|tpr\endcsname{0}
\expandafter\def\csname cvd@blind.payload|audioseal_base|P4a|tpr\endcsname{300}
\expandafter\def\csname cv@blind.payload|audioseal_base|detects90_all\endcsname{False}
\expandafter\def\csname cv@blind.payload|audioseal_base|tau\endcsname{0.875}
\expandafter\def\csname cvd@blind.payload|audioseal_base|tau\endcsname{44{,}536}
\expandafter\def\csname cv@blind.payload|audioseal_streaming|P1+A|fp\endcsname{0}
\expandafter\def\csname cvn@blind.payload|audioseal_streaming|P1+A|fp\endcsname{0}
\expandafter\def\csname cvd@blind.payload|audioseal_streaming|P1+A|fp\endcsname{5{,}559}
\expandafter\def\csname cv@blind.payload|audioseal_streaming|P1+A|tpr\endcsname{0}
\expandafter\def\csname cvn@blind.payload|audioseal_streaming|P1+A|tpr\endcsname{0}
\expandafter\def\csname cvd@blind.payload|audioseal_streaming|P1+A|tpr\endcsname{300}
\expandafter\def\csname cv@blind.payload|audioseal_streaming|P1|fp\endcsname{1}
\expandafter\def\csname cvn@blind.payload|audioseal_streaming|P1|fp\endcsname{1}
\expandafter\def\csname cvd@blind.payload|audioseal_streaming|P1|fp\endcsname{5{,}559}
\expandafter\def\csname cv@blind.payload|audioseal_streaming|P1|tpr\endcsname{0}
\expandafter\def\csname cvn@blind.payload|audioseal_streaming|P1|tpr\endcsname{0}
\expandafter\def\csname cvd@blind.payload|audioseal_streaming|P1|tpr\endcsname{300}
\expandafter\def\csname cv@blind.payload|audioseal_streaming|P2+A|fp\endcsname{1}
\expandafter\def\csname cvn@blind.payload|audioseal_streaming|P2+A|fp\endcsname{1}
\expandafter\def\csname cvd@blind.payload|audioseal_streaming|P2+A|fp\endcsname{5{,}559}
\expandafter\def\csname cv@blind.payload|audioseal_streaming|P2+A|tpr\endcsname{0}
\expandafter\def\csname cvn@blind.payload|audioseal_streaming|P2+A|tpr\endcsname{0}
\expandafter\def\csname cvd@blind.payload|audioseal_streaming|P2+A|tpr\endcsname{300}
\expandafter\def\csname cv@blind.payload|audioseal_streaming|P2|fp\endcsname{0}
\expandafter\def\csname cvn@blind.payload|audioseal_streaming|P2|fp\endcsname{0}
\expandafter\def\csname cvd@blind.payload|audioseal_streaming|P2|fp\endcsname{5{,}559}
\expandafter\def\csname cv@blind.payload|audioseal_streaming|P2|tpr\endcsname{0.0967}
\expandafter\def\csname cvn@blind.payload|audioseal_streaming|P2|tpr\endcsname{29}
\expandafter\def\csname cvd@blind.payload|audioseal_streaming|P2|tpr\endcsname{300}
\expandafter\def\csname cv@blind.payload|audioseal_streaming|P3+A|fp\endcsname{3}
\expandafter\def\csname cvn@blind.payload|audioseal_streaming|P3+A|fp\endcsname{3}
\expandafter\def\csname cvd@blind.payload|audioseal_streaming|P3+A|fp\endcsname{5{,}559}
\expandafter\def\csname cv@blind.payload|audioseal_streaming|P3+A|tpr\endcsname{0}
\expandafter\def\csname cvn@blind.payload|audioseal_streaming|P3+A|tpr\endcsname{0}
\expandafter\def\csname cvd@blind.payload|audioseal_streaming|P3+A|tpr\endcsname{300}
\expandafter\def\csname cv@blind.payload|audioseal_streaming|P3|fp\endcsname{3}
\expandafter\def\csname cvn@blind.payload|audioseal_streaming|P3|fp\endcsname{3}
\expandafter\def\csname cvd@blind.payload|audioseal_streaming|P3|fp\endcsname{5{,}559}
\expandafter\def\csname cv@blind.payload|audioseal_streaming|P3|tpr\endcsname{0}
\expandafter\def\csname cvn@blind.payload|audioseal_streaming|P3|tpr\endcsname{0}
\expandafter\def\csname cvd@blind.payload|audioseal_streaming|P3|tpr\endcsname{300}
\expandafter\def\csname cv@blind.payload|audioseal_streaming|P4a+A|fp\endcsname{2}
\expandafter\def\csname cvn@blind.payload|audioseal_streaming|P4a+A|fp\endcsname{2}
\expandafter\def\csname cvd@blind.payload|audioseal_streaming|P4a+A|fp\endcsname{5{,}559}
\expandafter\def\csname cv@blind.payload|audioseal_streaming|P4a+A|tpr\endcsname{0}
\expandafter\def\csname cvn@blind.payload|audioseal_streaming|P4a+A|tpr\endcsname{0}
\expandafter\def\csname cvd@blind.payload|audioseal_streaming|P4a+A|tpr\endcsname{300}
\expandafter\def\csname cv@blind.payload|audioseal_streaming|P4a|fp\endcsname{3}
\expandafter\def\csname cvn@blind.payload|audioseal_streaming|P4a|fp\endcsname{3}
\expandafter\def\csname cvd@blind.payload|audioseal_streaming|P4a|fp\endcsname{5{,}559}
\expandafter\def\csname cv@blind.payload|audioseal_streaming|P4a|tpr\endcsname{0}
\expandafter\def\csname cvn@blind.payload|audioseal_streaming|P4a|tpr\endcsname{0}
\expandafter\def\csname cvd@blind.payload|audioseal_streaming|P4a|tpr\endcsname{300}
\expandafter\def\csname cv@blind.payload|audioseal_streaming|detects90_all\endcsname{False}
\expandafter\def\csname cv@blind.payload|audioseal_streaming|tau\endcsname{0.875}
\expandafter\def\csname cvd@blind.payload|audioseal_streaming|tau\endcsname{44{,}536}
\expandafter\def\csname cv@blind.payload|aware|P1+A|fp\endcsname{0}
\expandafter\def\csname cvn@blind.payload|aware|P1+A|fp\endcsname{0}
\expandafter\def\csname cvd@blind.payload|aware|P1+A|fp\endcsname{5{,}559}
\expandafter\def\csname cv@blind.payload|aware|P1+A|tpr\endcsname{0.523}
\expandafter\def\csname cvn@blind.payload|aware|P1+A|tpr\endcsname{157}
\expandafter\def\csname cvd@blind.payload|aware|P1+A|tpr\endcsname{300}
\expandafter\def\csname cv@blind.payload|aware|P1|fp\endcsname{1}
\expandafter\def\csname cvn@blind.payload|aware|P1|fp\endcsname{1}
\expandafter\def\csname cvd@blind.payload|aware|P1|fp\endcsname{5{,}559}
\expandafter\def\csname cv@blind.payload|aware|P1|tpr\endcsname{0.547}
\expandafter\def\csname cvn@blind.payload|aware|P1|tpr\endcsname{164}
\expandafter\def\csname cvd@blind.payload|aware|P1|tpr\endcsname{300}
\expandafter\def\csname cv@blind.payload|aware|P2+A|fp\endcsname{1}
\expandafter\def\csname cvn@blind.payload|aware|P2+A|fp\endcsname{1}
\expandafter\def\csname cvd@blind.payload|aware|P2+A|fp\endcsname{5{,}559}
\expandafter\def\csname cv@blind.payload|aware|P2+A|tpr\endcsname{0.43}
\expandafter\def\csname cvn@blind.payload|aware|P2+A|tpr\endcsname{129}
\expandafter\def\csname cvd@blind.payload|aware|P2+A|tpr\endcsname{300}
\expandafter\def\csname cv@blind.payload|aware|P2|fp\endcsname{2}
\expandafter\def\csname cvn@blind.payload|aware|P2|fp\endcsname{2}
\expandafter\def\csname cvd@blind.payload|aware|P2|fp\endcsname{5{,}559}
\expandafter\def\csname cv@blind.payload|aware|P2|tpr\endcsname{0.5}
\expandafter\def\csname cvn@blind.payload|aware|P2|tpr\endcsname{150}
\expandafter\def\csname cvd@blind.payload|aware|P2|tpr\endcsname{300}
\expandafter\def\csname cv@blind.payload|aware|P3+A|fp\endcsname{1}
\expandafter\def\csname cvn@blind.payload|aware|P3+A|fp\endcsname{1}
\expandafter\def\csname cvd@blind.payload|aware|P3+A|fp\endcsname{5{,}559}
\expandafter\def\csname cv@blind.payload|aware|P3+A|tpr\endcsname{0.493}
\expandafter\def\csname cvn@blind.payload|aware|P3+A|tpr\endcsname{148}
\expandafter\def\csname cvd@blind.payload|aware|P3+A|tpr\endcsname{300}
\expandafter\def\csname cv@blind.payload|aware|P3|fp\endcsname{1}
\expandafter\def\csname cvn@blind.payload|aware|P3|fp\endcsname{1}
\expandafter\def\csname cvd@blind.payload|aware|P3|fp\endcsname{5{,}559}
\expandafter\def\csname cv@blind.payload|aware|P3|tpr\endcsname{0.493}
\expandafter\def\csname cvn@blind.payload|aware|P3|tpr\endcsname{148}
\expandafter\def\csname cvd@blind.payload|aware|P3|tpr\endcsname{300}
\expandafter\def\csname cv@blind.payload|aware|P4a+A|fp\endcsname{2}
\expandafter\def\csname cvn@blind.payload|aware|P4a+A|fp\endcsname{2}
\expandafter\def\csname cvd@blind.payload|aware|P4a+A|fp\endcsname{5{,}559}
\expandafter\def\csname cv@blind.payload|aware|P4a+A|tpr\endcsname{0.193}
\expandafter\def\csname cvn@blind.payload|aware|P4a+A|tpr\endcsname{58}
\expandafter\def\csname cvd@blind.payload|aware|P4a+A|tpr\endcsname{300}
\expandafter\def\csname cv@blind.payload|aware|P4a|fp\endcsname{1}
\expandafter\def\csname cvn@blind.payload|aware|P4a|fp\endcsname{1}
\expandafter\def\csname cvd@blind.payload|aware|P4a|fp\endcsname{5{,}559}
\expandafter\def\csname cv@blind.payload|aware|P4a|tpr\endcsname{0.2}
\expandafter\def\csname cvn@blind.payload|aware|P4a|tpr\endcsname{60}
\expandafter\def\csname cvd@blind.payload|aware|P4a|tpr\endcsname{300}
\expandafter\def\csname cv@blind.payload|aware|detects90_all\endcsname{False}
\expandafter\def\csname cv@blind.payload|aware|tau\endcsname{0.85}
\expandafter\def\csname cvd@blind.payload|aware|tau\endcsname{44{,}536}
\expandafter\def\csname cv@blind.presence|audioseal_base|P1+A|fp\endcsname{5}
\expandafter\def\csname cvn@blind.presence|audioseal_base|P1+A|fp\endcsname{5}
\expandafter\def\csname cvd@blind.presence|audioseal_base|P1+A|fp\endcsname{5{,}559}
\expandafter\def\csname cv@blind.presence|audioseal_base|P1+A|tpr\endcsname{0.0167}
\expandafter\def\csname cvn@blind.presence|audioseal_base|P1+A|tpr\endcsname{5}
\expandafter\def\csname cvd@blind.presence|audioseal_base|P1+A|tpr\endcsname{300}
\expandafter\def\csname cv@blind.presence|audioseal_base|P1|fp\endcsname{1}
\expandafter\def\csname cvn@blind.presence|audioseal_base|P1|fp\endcsname{1}
\expandafter\def\csname cvd@blind.presence|audioseal_base|P1|fp\endcsname{5{,}559}
\expandafter\def\csname cv@blind.presence|audioseal_base|P1|tpr\endcsname{0.327}
\expandafter\def\csname cvn@blind.presence|audioseal_base|P1|tpr\endcsname{98}
\expandafter\def\csname cvd@blind.presence|audioseal_base|P1|tpr\endcsname{300}
\expandafter\def\csname cv@blind.presence|audioseal_base|P2+A|fp\endcsname{3}
\expandafter\def\csname cvn@blind.presence|audioseal_base|P2+A|fp\endcsname{3}
\expandafter\def\csname cvd@blind.presence|audioseal_base|P2+A|fp\endcsname{5{,}559}
\expandafter\def\csname cv@blind.presence|audioseal_base|P2+A|tpr\endcsname{0.0333}
\expandafter\def\csname cvn@blind.presence|audioseal_base|P2+A|tpr\endcsname{10}
\expandafter\def\csname cvd@blind.presence|audioseal_base|P2+A|tpr\endcsname{300}
\expandafter\def\csname cv@blind.presence|audioseal_base|P2|fp\endcsname{1}
\expandafter\def\csname cvn@blind.presence|audioseal_base|P2|fp\endcsname{1}
\expandafter\def\csname cvd@blind.presence|audioseal_base|P2|fp\endcsname{5{,}559}
\expandafter\def\csname cv@blind.presence|audioseal_base|P2|tpr\endcsname{0.973}
\expandafter\def\csname cvn@blind.presence|audioseal_base|P2|tpr\endcsname{292}
\expandafter\def\csname cvd@blind.presence|audioseal_base|P2|tpr\endcsname{300}
\expandafter\def\csname cv@blind.presence|audioseal_base|P3+A|fp\endcsname{1}
\expandafter\def\csname cvn@blind.presence|audioseal_base|P3+A|fp\endcsname{1}
\expandafter\def\csname cvd@blind.presence|audioseal_base|P3+A|fp\endcsname{5{,}559}
\expandafter\def\csname cv@blind.presence|audioseal_base|P3+A|tpr\endcsname{0.0167}
\expandafter\def\csname cvn@blind.presence|audioseal_base|P3+A|tpr\endcsname{5}
\expandafter\def\csname cvd@blind.presence|audioseal_base|P3+A|tpr\endcsname{300}
\expandafter\def\csname cv@blind.presence|audioseal_base|P3|fp\endcsname{2}
\expandafter\def\csname cvn@blind.presence|audioseal_base|P3|fp\endcsname{2}
\expandafter\def\csname cvd@blind.presence|audioseal_base|P3|fp\endcsname{5{,}559}
\expandafter\def\csname cv@blind.presence|audioseal_base|P3|tpr\endcsname{0.417}
\expandafter\def\csname cvn@blind.presence|audioseal_base|P3|tpr\endcsname{125}
\expandafter\def\csname cvd@blind.presence|audioseal_base|P3|tpr\endcsname{300}
\expandafter\def\csname cv@blind.presence|audioseal_base|P4a+A|fp\endcsname{3}
\expandafter\def\csname cvn@blind.presence|audioseal_base|P4a+A|fp\endcsname{3}
\expandafter\def\csname cvd@blind.presence|audioseal_base|P4a+A|fp\endcsname{5{,}559}
\expandafter\def\csname cv@blind.presence|audioseal_base|P4a+A|tpr\endcsname{0}
\expandafter\def\csname cvn@blind.presence|audioseal_base|P4a+A|tpr\endcsname{0}
\expandafter\def\csname cvd@blind.presence|audioseal_base|P4a+A|tpr\endcsname{300}
\expandafter\def\csname cv@blind.presence|audioseal_base|P4a|fp\endcsname{1}
\expandafter\def\csname cvn@blind.presence|audioseal_base|P4a|fp\endcsname{1}
\expandafter\def\csname cvd@blind.presence|audioseal_base|P4a|fp\endcsname{5{,}559}
\expandafter\def\csname cv@blind.presence|audioseal_base|P4a|tpr\endcsname{0.0467}
\expandafter\def\csname cvn@blind.presence|audioseal_base|P4a|tpr\endcsname{14}
\expandafter\def\csname cvd@blind.presence|audioseal_base|P4a|tpr\endcsname{300}
\expandafter\def\csname cv@blind.presence|audioseal_base|detects90_all\endcsname{False}
\expandafter\def\csname cv@blind.presence|audioseal_base|tau\endcsname{0.166}
\expandafter\def\csname cvd@blind.presence|audioseal_base|tau\endcsname{44{,}536}
\expandafter\def\csname cv@blind.presence|audioseal_streaming|P1+A|fp\endcsname{0}
\expandafter\def\csname cvn@blind.presence|audioseal_streaming|P1+A|fp\endcsname{0}
\expandafter\def\csname cvd@blind.presence|audioseal_streaming|P1+A|fp\endcsname{5{,}559}
\expandafter\def\csname cv@blind.presence|audioseal_streaming|P1+A|tpr\endcsname{0}
\expandafter\def\csname cvn@blind.presence|audioseal_streaming|P1+A|tpr\endcsname{0}
\expandafter\def\csname cvd@blind.presence|audioseal_streaming|P1+A|tpr\endcsname{300}
\expandafter\def\csname cv@blind.presence|audioseal_streaming|P1|fp\endcsname{0}
\expandafter\def\csname cvn@blind.presence|audioseal_streaming|P1|fp\endcsname{0}
\expandafter\def\csname cvd@blind.presence|audioseal_streaming|P1|fp\endcsname{5{,}559}
\expandafter\def\csname cv@blind.presence|audioseal_streaming|P1|tpr\endcsname{0}
\expandafter\def\csname cvn@blind.presence|audioseal_streaming|P1|tpr\endcsname{0}
\expandafter\def\csname cvd@blind.presence|audioseal_streaming|P1|tpr\endcsname{300}
\expandafter\def\csname cv@blind.presence|audioseal_streaming|P2+A|fp\endcsname{3}
\expandafter\def\csname cvn@blind.presence|audioseal_streaming|P2+A|fp\endcsname{3}
\expandafter\def\csname cvd@blind.presence|audioseal_streaming|P2+A|fp\endcsname{5{,}559}
\expandafter\def\csname cv@blind.presence|audioseal_streaming|P2+A|tpr\endcsname{0}
\expandafter\def\csname cvn@blind.presence|audioseal_streaming|P2+A|tpr\endcsname{0}
\expandafter\def\csname cvd@blind.presence|audioseal_streaming|P2+A|tpr\endcsname{300}
\expandafter\def\csname cv@blind.presence|audioseal_streaming|P2|fp\endcsname{1}
\expandafter\def\csname cvn@blind.presence|audioseal_streaming|P2|fp\endcsname{1}
\expandafter\def\csname cvd@blind.presence|audioseal_streaming|P2|fp\endcsname{5{,}559}
\expandafter\def\csname cv@blind.presence|audioseal_streaming|P2|tpr\endcsname{0.387}
\expandafter\def\csname cvn@blind.presence|audioseal_streaming|P2|tpr\endcsname{116}
\expandafter\def\csname cvd@blind.presence|audioseal_streaming|P2|tpr\endcsname{300}
\expandafter\def\csname cv@blind.presence|audioseal_streaming|P3+A|fp\endcsname{2}
\expandafter\def\csname cvn@blind.presence|audioseal_streaming|P3+A|fp\endcsname{2}
\expandafter\def\csname cvd@blind.presence|audioseal_streaming|P3+A|fp\endcsname{5{,}559}
\expandafter\def\csname cv@blind.presence|audioseal_streaming|P3+A|tpr\endcsname{0}
\expandafter\def\csname cvn@blind.presence|audioseal_streaming|P3+A|tpr\endcsname{0}
\expandafter\def\csname cvd@blind.presence|audioseal_streaming|P3+A|tpr\endcsname{300}
\expandafter\def\csname cv@blind.presence|audioseal_streaming|P3|fp\endcsname{4}
\expandafter\def\csname cvn@blind.presence|audioseal_streaming|P3|fp\endcsname{4}
\expandafter\def\csname cvd@blind.presence|audioseal_streaming|P3|fp\endcsname{5{,}559}
\expandafter\def\csname cv@blind.presence|audioseal_streaming|P3|tpr\endcsname{0}
\expandafter\def\csname cvn@blind.presence|audioseal_streaming|P3|tpr\endcsname{0}
\expandafter\def\csname cvd@blind.presence|audioseal_streaming|P3|tpr\endcsname{300}
\expandafter\def\csname cv@blind.presence|audioseal_streaming|P4a+A|fp\endcsname{1}
\expandafter\def\csname cvn@blind.presence|audioseal_streaming|P4a+A|fp\endcsname{1}
\expandafter\def\csname cvd@blind.presence|audioseal_streaming|P4a+A|fp\endcsname{5{,}559}
\expandafter\def\csname cv@blind.presence|audioseal_streaming|P4a+A|tpr\endcsname{0.00333}
\expandafter\def\csname cvn@blind.presence|audioseal_streaming|P4a+A|tpr\endcsname{1}
\expandafter\def\csname cvd@blind.presence|audioseal_streaming|P4a+A|tpr\endcsname{300}
\expandafter\def\csname cv@blind.presence|audioseal_streaming|P4a|fp\endcsname{2}
\expandafter\def\csname cvn@blind.presence|audioseal_streaming|P4a|fp\endcsname{2}
\expandafter\def\csname cvd@blind.presence|audioseal_streaming|P4a|fp\endcsname{5{,}559}
\expandafter\def\csname cv@blind.presence|audioseal_streaming|P4a|tpr\endcsname{0}
\expandafter\def\csname cvn@blind.presence|audioseal_streaming|P4a|tpr\endcsname{0}
\expandafter\def\csname cvd@blind.presence|audioseal_streaming|P4a|tpr\endcsname{300}
\expandafter\def\csname cv@blind.presence|audioseal_streaming|detects90_all\endcsname{False}
\expandafter\def\csname cv@blind.presence|audioseal_streaming|tau\endcsname{0.187}
\expandafter\def\csname cvd@blind.presence|audioseal_streaming|tau\endcsname{44{,}536}
\expandafter\def\csname cv@blind.presence|aware|P1+A|fp\endcsname{6}
\expandafter\def\csname cvn@blind.presence|aware|P1+A|fp\endcsname{6}
\expandafter\def\csname cvd@blind.presence|aware|P1+A|fp\endcsname{5{,}559}
\expandafter\def\csname cv@blind.presence|aware|P1+A|tpr\endcsname{0.29}
\expandafter\def\csname cvn@blind.presence|aware|P1+A|tpr\endcsname{87}
\expandafter\def\csname cvd@blind.presence|aware|P1+A|tpr\endcsname{300}
\expandafter\def\csname cv@blind.presence|aware|P1|fp\endcsname{9}
\expandafter\def\csname cvn@blind.presence|aware|P1|fp\endcsname{9}
\expandafter\def\csname cvd@blind.presence|aware|P1|fp\endcsname{5{,}559}
\expandafter\def\csname cv@blind.presence|aware|P1|tpr\endcsname{0.25}
\expandafter\def\csname cvn@blind.presence|aware|P1|tpr\endcsname{75}
\expandafter\def\csname cvd@blind.presence|aware|P1|tpr\endcsname{300}
\expandafter\def\csname cv@blind.presence|aware|P2+A|fp\endcsname{7}
\expandafter\def\csname cvn@blind.presence|aware|P2+A|fp\endcsname{7}
\expandafter\def\csname cvd@blind.presence|aware|P2+A|fp\endcsname{5{,}559}
\expandafter\def\csname cv@blind.presence|aware|P2+A|tpr\endcsname{0.17}
\expandafter\def\csname cvn@blind.presence|aware|P2+A|tpr\endcsname{51}
\expandafter\def\csname cvd@blind.presence|aware|P2+A|tpr\endcsname{300}
\expandafter\def\csname cv@blind.presence|aware|P2|fp\endcsname{6}
\expandafter\def\csname cvn@blind.presence|aware|P2|fp\endcsname{6}
\expandafter\def\csname cvd@blind.presence|aware|P2|fp\endcsname{5{,}559}
\expandafter\def\csname cv@blind.presence|aware|P2|tpr\endcsname{0.247}
\expandafter\def\csname cvn@blind.presence|aware|P2|tpr\endcsname{74}
\expandafter\def\csname cvd@blind.presence|aware|P2|tpr\endcsname{300}
\expandafter\def\csname cv@blind.presence|aware|P3+A|fp\endcsname{5}
\expandafter\def\csname cvn@blind.presence|aware|P3+A|fp\endcsname{5}
\expandafter\def\csname cvd@blind.presence|aware|P3+A|fp\endcsname{5{,}559}
\expandafter\def\csname cv@blind.presence|aware|P3+A|tpr\endcsname{0.193}
\expandafter\def\csname cvn@blind.presence|aware|P3+A|tpr\endcsname{58}
\expandafter\def\csname cvd@blind.presence|aware|P3+A|tpr\endcsname{300}
\expandafter\def\csname cv@blind.presence|aware|P3|fp\endcsname{4}
\expandafter\def\csname cvn@blind.presence|aware|P3|fp\endcsname{4}
\expandafter\def\csname cvd@blind.presence|aware|P3|fp\endcsname{5{,}559}
\expandafter\def\csname cv@blind.presence|aware|P3|tpr\endcsname{0.237}
\expandafter\def\csname cvn@blind.presence|aware|P3|tpr\endcsname{71}
\expandafter\def\csname cvd@blind.presence|aware|P3|tpr\endcsname{300}
\expandafter\def\csname cv@blind.presence|aware|P4a+A|fp\endcsname{2}
\expandafter\def\csname cvn@blind.presence|aware|P4a+A|fp\endcsname{2}
\expandafter\def\csname cvd@blind.presence|aware|P4a+A|fp\endcsname{5{,}559}
\expandafter\def\csname cv@blind.presence|aware|P4a+A|tpr\endcsname{0.00333}
\expandafter\def\csname cvn@blind.presence|aware|P4a+A|tpr\endcsname{1}
\expandafter\def\csname cvd@blind.presence|aware|P4a+A|tpr\endcsname{300}
\expandafter\def\csname cv@blind.presence|aware|P4a|fp\endcsname{3}
\expandafter\def\csname cvn@blind.presence|aware|P4a|fp\endcsname{3}
\expandafter\def\csname cvd@blind.presence|aware|P4a|fp\endcsname{5{,}559}
\expandafter\def\csname cv@blind.presence|aware|P4a|tpr\endcsname{0.00667}
\expandafter\def\csname cvn@blind.presence|aware|P4a|tpr\endcsname{2}
\expandafter\def\csname cvd@blind.presence|aware|P4a|tpr\endcsname{300}
\expandafter\def\csname cv@blind.presence|aware|detects90_all\endcsname{False}
\expandafter\def\csname cv@blind.presence|aware|tau\endcsname{0.556}
\expandafter\def\csname cvd@blind.presence|aware|tau\endcsname{44{,}536}
\expandafter\def\csname cv@blind.presence|perth|P1+A|fp\endcsname{0}
\expandafter\def\csname cvn@blind.presence|perth|P1+A|fp\endcsname{0}
\expandafter\def\csname cvd@blind.presence|perth|P1+A|fp\endcsname{5{,}559}
\expandafter\def\csname cv@blind.presence|perth|P1+A|tpr\endcsname{0.827}
\expandafter\def\csname cvn@blind.presence|perth|P1+A|tpr\endcsname{248}
\expandafter\def\csname cvd@blind.presence|perth|P1+A|tpr\endcsname{300}
\expandafter\def\csname cv@blind.presence|perth|P1|fp\endcsname{4}
\expandafter\def\csname cvn@blind.presence|perth|P1|fp\endcsname{4}
\expandafter\def\csname cvd@blind.presence|perth|P1|fp\endcsname{5{,}559}
\expandafter\def\csname cv@blind.presence|perth|P1|tpr\endcsname{0.943}
\expandafter\def\csname cvn@blind.presence|perth|P1|tpr\endcsname{283}
\expandafter\def\csname cvd@blind.presence|perth|P1|tpr\endcsname{300}
\expandafter\def\csname cv@blind.presence|perth|P2+A|fp\endcsname{1}
\expandafter\def\csname cvn@blind.presence|perth|P2+A|fp\endcsname{1}
\expandafter\def\csname cvd@blind.presence|perth|P2+A|fp\endcsname{5{,}559}
\expandafter\def\csname cv@blind.presence|perth|P2+A|tpr\endcsname{0.683}
\expandafter\def\csname cvn@blind.presence|perth|P2+A|tpr\endcsname{205}
\expandafter\def\csname cvd@blind.presence|perth|P2+A|tpr\endcsname{300}
\expandafter\def\csname cv@blind.presence|perth|P2|fp\endcsname{3}
\expandafter\def\csname cvn@blind.presence|perth|P2|fp\endcsname{3}
\expandafter\def\csname cvd@blind.presence|perth|P2|fp\endcsname{5{,}559}
\expandafter\def\csname cv@blind.presence|perth|P2|tpr\endcsname{0.86}
\expandafter\def\csname cvn@blind.presence|perth|P2|tpr\endcsname{258}
\expandafter\def\csname cvd@blind.presence|perth|P2|tpr\endcsname{300}
\expandafter\def\csname cv@blind.presence|perth|P3+A|fp\endcsname{1}
\expandafter\def\csname cvn@blind.presence|perth|P3+A|fp\endcsname{1}
\expandafter\def\csname cvd@blind.presence|perth|P3+A|fp\endcsname{5{,}559}
\expandafter\def\csname cv@blind.presence|perth|P3+A|tpr\endcsname{0.47}
\expandafter\def\csname cvn@blind.presence|perth|P3+A|tpr\endcsname{141}
\expandafter\def\csname cvd@blind.presence|perth|P3+A|tpr\endcsname{300}
\expandafter\def\csname cv@blind.presence|perth|P3|fp\endcsname{6}
\expandafter\def\csname cvn@blind.presence|perth|P3|fp\endcsname{6}
\expandafter\def\csname cvd@blind.presence|perth|P3|fp\endcsname{5{,}559}
\expandafter\def\csname cv@blind.presence|perth|P3|tpr\endcsname{0.8}
\expandafter\def\csname cvn@blind.presence|perth|P3|tpr\endcsname{240}
\expandafter\def\csname cvd@blind.presence|perth|P3|tpr\endcsname{300}
\expandafter\def\csname cv@blind.presence|perth|P4a+A|fp\endcsname{0}
\expandafter\def\csname cvn@blind.presence|perth|P4a+A|fp\endcsname{0}
\expandafter\def\csname cvd@blind.presence|perth|P4a+A|fp\endcsname{5{,}559}
\expandafter\def\csname cv@blind.presence|perth|P4a+A|tpr\endcsname{0.0733}
\expandafter\def\csname cvn@blind.presence|perth|P4a+A|tpr\endcsname{22}
\expandafter\def\csname cvd@blind.presence|perth|P4a+A|tpr\endcsname{300}
\expandafter\def\csname cv@blind.presence|perth|P4a|fp\endcsname{0}
\expandafter\def\csname cvn@blind.presence|perth|P4a|fp\endcsname{0}
\expandafter\def\csname cvd@blind.presence|perth|P4a|fp\endcsname{5{,}559}
\expandafter\def\csname cv@blind.presence|perth|P4a|tpr\endcsname{0.293}
\expandafter\def\csname cvn@blind.presence|perth|P4a|tpr\endcsname{88}
\expandafter\def\csname cvd@blind.presence|perth|P4a|tpr\endcsname{300}
\expandafter\def\csname cv@blind.presence|perth|detects90_all\endcsname{False}
\expandafter\def\csname cv@blind.presence|perth|tau\endcsname{0.578}
\expandafter\def\csname cvd@blind.presence|perth|tau\endcsname{44{,}536}
\expandafter\def\csname cv@conf.g722_stl_vectors\endcsname{5/5}
\expandafter\def\csname cvn@conf.g722_stl_vectors\endcsname{5}
\expandafter\def\csname cvd@conf.g722_stl_vectors\endcsname{5}
\expandafter\def\csname cv@conf.opus_rfc8251_16000\endcsname{24/24}
\expandafter\def\csname cvn@conf.opus_rfc8251_16000\endcsname{24}
\expandafter\def\csname cvd@conf.opus_rfc8251_16000\endcsname{24}
\expandafter\def\csname cv@conf.opus_rfc8251_48000\endcsname{24/24}
\expandafter\def\csname cvn@conf.opus_rfc8251_48000\endcsname{24}
\expandafter\def\csname cvd@conf.opus_rfc8251_48000\endcsname{24}
\expandafter\def\csname cv@ctie.craw_core_tie|C0\endcsname{6}
\expandafter\def\csname cvn@ctie.craw_core_tie|C0\endcsname{6}
\expandafter\def\csname cvd@ctie.craw_core_tie|C0\endcsname{5{,}567}
\expandafter\def\csname cv@ctie.craw_core_tie|P1\endcsname{4}
\expandafter\def\csname cvn@ctie.craw_core_tie|P1\endcsname{4}
\expandafter\def\csname cvd@ctie.craw_core_tie|P1\endcsname{5{,}567}
\expandafter\def\csname cv@ctie.craw_core_tie|P2\endcsname{7}
\expandafter\def\csname cvn@ctie.craw_core_tie|P2\endcsname{7}
\expandafter\def\csname cvd@ctie.craw_core_tie|P2\endcsname{5{,}567}
\expandafter\def\csname cv@ctie.craw_core_tie|P3\endcsname{6}
\expandafter\def\csname cvn@ctie.craw_core_tie|P3\endcsname{6}
\expandafter\def\csname cvd@ctie.craw_core_tie|P3\endcsname{5{,}567}
\expandafter\def\csname cv@ctie.craw_core_tie|P4a\endcsname{4}
\expandafter\def\csname cvn@ctie.craw_core_tie|P4a\endcsname{4}
\expandafter\def\csname cvd@ctie.craw_core_tie|P4a\endcsname{5{,}567}
\expandafter\def\csname cv@e1s.as_evs_worst|host\endcsname{F5-TTS}
\expandafter\def\csname cv@e1s.as_evs_worst|paired_diff\endcsname{-34.6}
\expandafter\def\csname cvlo@e1s.as_evs_worst|paired_diff\endcsname{-41.9}
\expandafter\def\csname cvhi@e1s.as_evs_worst|paired_diff\endcsname{-27.1}
\expandafter\def\csname cvd@e1s.as_evs_worst|paired_diff\endcsname{298}
\expandafter\def\csname cv@e1s.as_p1p3_max\endcsname{22}
\expandafter\def\csname cvn@e1s.as_p1p3_max\endcsname{22}
\expandafter\def\csname cvd@e1s.as_p1p3_max\endcsname{300}
\expandafter\def\csname cv@e1s.clipped_items|chatterbox\endcsname{80}
\expandafter\def\csname cvn@e1s.clipped_items|chatterbox\endcsname{80}
\expandafter\def\csname cvd@e1s.clipped_items|chatterbox\endcsname{300}
\expandafter\def\csname cv@e1s.clipped_items|cosyvoice2\endcsname{135}
\expandafter\def\csname cvn@e1s.clipped_items|cosyvoice2\endcsname{135}
\expandafter\def\csname cvd@e1s.clipped_items|cosyvoice2\endcsname{300}
\expandafter\def\csname cv@e1s.clipped_items|f5tts\endcsname{50}
\expandafter\def\csname cvn@e1s.clipped_items|f5tts\endcsname{50}
\expandafter\def\csname cvd@e1s.clipped_items|f5tts\endcsname{300}
\expandafter\def\csname cv@e1s.clipped_samples_max\endcsname{1{,}208}
\expandafter\def\csname cvn@e1s.clipped_samples_max\endcsname{1{,}208}
\expandafter\def\csname cv@e1s.clipped_samples|chatterbox\endcsname{386}
\expandafter\def\csname cvn@e1s.clipped_samples|chatterbox\endcsname{386}
\expandafter\def\csname cv@e1s.clipped_samples|cosyvoice2\endcsname{1{,}208}
\expandafter\def\csname cvn@e1s.clipped_samples|cosyvoice2\endcsname{1{,}208}
\expandafter\def\csname cv@e1s.clipped_samples|f5tts\endcsname{806}
\expandafter\def\csname cvn@e1s.clipped_samples|f5tts\endcsname{806}
\expandafter\def\csname cv@e1s.craw_min\endcsname{289}
\expandafter\def\csname cvn@e1s.craw_min\endcsname{289}
\expandafter\def\csname cvd@e1s.craw_min\endcsname{298}
\expandafter\def\csname cv@e1s.e1_n_families\endcsname{3}
\expandafter\def\csname cvn@e1s.e1_n_families\endcsname{3}
\expandafter\def\csname cvd@e1s.e1_n_families\endcsname{5}
\expandafter\def\csname cv@e1s.e1_same_all_hosts\endcsname{True}
\expandafter\def\csname cv@e1s.e2_met\endcsname{0}
\expandafter\def\csname cvn@e1s.e2_met\endcsname{0}
\expandafter\def\csname cvd@e1s.e2_met\endcsname{21}
\expandafter\def\csname cv@e1s.e3_all_replicate\endcsname{True}
\expandafter\def\csname cv@e1s.hosts_included\endcsname{chatterbox,cosyvoice2,f5tts}
\expandafter\def\csname cv@e1s.n_hosts_word\endcsname{three}
\expandafter\def\csname cvn@e1s.n_hosts_word\endcsname{3}
\expandafter\def\csname cv@e1s.neg_cal_cells\endcsname{243}
\expandafter\def\csname cvn@e1s.neg_cal_cells\endcsname{243}
\expandafter\def\csname cv@e1s.neg_cal_dettasks\endcsname{9}
\expandafter\def\csname cvn@e1s.neg_cal_dettasks\endcsname{9}
\expandafter\def\csname cv@e1s.neg_cal_max\endcsname{2}
\expandafter\def\csname cvn@e1s.neg_cal_max\endcsname{2}
\expandafter\def\csname cv@e1s.neg_cal_profiles\endcsname{9}
\expandafter\def\csname cvn@e1s.neg_cal_profiles\endcsname{9}
\expandafter\def\csname cv@e1s.perth_aware_p4a_max_frac\endcsname{0.228}
\expandafter\def\csname cv@e1s.perth_p4a_worst|host\endcsname{CosyVoice~2}
\expandafter\def\csname cv@e1s.perth_p4a_worst|paired_diff\endcsname{-27.3}
\expandafter\def\csname cvlo@e1s.perth_p4a_worst|paired_diff\endcsname{-35.3}
\expandafter\def\csname cvhi@e1s.perth_p4a_worst|paired_diff\endcsname{-19.1}
\expandafter\def\csname cvd@e1s.perth_p4a_worst|paired_diff\endcsname{300}
\expandafter\def\csname cv@e1s.pred_all_true\endcsname{True}
\expandafter\def\csname cv@e1s.valid_min\endcsname{298}
\expandafter\def\csname cvn@e1s.valid_min\endcsname{298}
\expandafter\def\csname cvd@e1s.valid_min\endcsname{300}
\expandafter\def\csname cv@ext1.ext1|E1_drop|chatterbox|audioseal_base|P1\endcsname{0.973}
\expandafter\def\csname cvlo@ext1.ext1|E1_drop|chatterbox|audioseal_base|P1\endcsname{0.953}
\expandafter\def\csname cvhi@ext1.ext1|E1_drop|chatterbox|audioseal_base|P1\endcsname{0.99}
\expandafter\def\csname cvd@ext1.ext1|E1_drop|chatterbox|audioseal_base|P1\endcsname{300}
\expandafter\def\csname cv@ext1.ext1|E1_drop|chatterbox|audioseal_base|P2\endcsname{0.853}
\expandafter\def\csname cvlo@ext1.ext1|E1_drop|chatterbox|audioseal_base|P2\endcsname{0.812}
\expandafter\def\csname cvhi@ext1.ext1|E1_drop|chatterbox|audioseal_base|P2\endcsname{0.893}
\expandafter\def\csname cvd@ext1.ext1|E1_drop|chatterbox|audioseal_base|P2\endcsname{300}
\expandafter\def\csname cv@ext1.ext1|E1_drop|chatterbox|audioseal_base|P3\endcsname{0.963}
\expandafter\def\csname cvlo@ext1.ext1|E1_drop|chatterbox|audioseal_base|P3\endcsname{0.943}
\expandafter\def\csname cvhi@ext1.ext1|E1_drop|chatterbox|audioseal_base|P3\endcsname{0.983}
\expandafter\def\csname cvd@ext1.ext1|E1_drop|chatterbox|audioseal_base|P3\endcsname{300}
\expandafter\def\csname cv@ext1.ext1|E1_drop|chatterbox|audioseal_base|P4a\endcsname{1}
\expandafter\def\csname cvlo@ext1.ext1|E1_drop|chatterbox|audioseal_base|P4a\endcsname{1}
\expandafter\def\csname cvhi@ext1.ext1|E1_drop|chatterbox|audioseal_base|P4a\endcsname{1}
\expandafter\def\csname cvd@ext1.ext1|E1_drop|chatterbox|audioseal_base|P4a\endcsname{300}
\expandafter\def\csname cv@ext1.ext1|E1_drop|chatterbox|aware|P1\endcsname{0.157}
\expandafter\def\csname cvlo@ext1.ext1|E1_drop|chatterbox|aware|P1\endcsname{0.114}
\expandafter\def\csname cvhi@ext1.ext1|E1_drop|chatterbox|aware|P1\endcsname{0.203}
\expandafter\def\csname cvd@ext1.ext1|E1_drop|chatterbox|aware|P1\endcsname{300}
\expandafter\def\csname cv@ext1.ext1|E1_drop|chatterbox|aware|P2\endcsname{0.163}
\expandafter\def\csname cvlo@ext1.ext1|E1_drop|chatterbox|aware|P2\endcsname{0.121}
\expandafter\def\csname cvhi@ext1.ext1|E1_drop|chatterbox|aware|P2\endcsname{0.211}
\expandafter\def\csname cvd@ext1.ext1|E1_drop|chatterbox|aware|P2\endcsname{300}
\expandafter\def\csname cv@ext1.ext1|E1_drop|chatterbox|aware|P3\endcsname{0.273}
\expandafter\def\csname cvlo@ext1.ext1|E1_drop|chatterbox|aware|P3\endcsname{0.223}
\expandafter\def\csname cvhi@ext1.ext1|E1_drop|chatterbox|aware|P3\endcsname{0.32}
\expandafter\def\csname cvd@ext1.ext1|E1_drop|chatterbox|aware|P3\endcsname{300}
\expandafter\def\csname cv@ext1.ext1|E1_drop|chatterbox|aware|P4a\endcsname{0.863}
\expandafter\def\csname cvlo@ext1.ext1|E1_drop|chatterbox|aware|P4a\endcsname{0.822}
\expandafter\def\csname cvhi@ext1.ext1|E1_drop|chatterbox|aware|P4a\endcsname{0.903}
\expandafter\def\csname cvd@ext1.ext1|E1_drop|chatterbox|aware|P4a\endcsname{300}
\expandafter\def\csname cv@ext1.ext1|E1_drop|chatterbox|craw|P1\endcsname{0}
\expandafter\def\csname cvlo@ext1.ext1|E1_drop|chatterbox|craw|P1\endcsname{0}
\expandafter\def\csname cvhi@ext1.ext1|E1_drop|chatterbox|craw|P1\endcsname{0}
\expandafter\def\csname cvd@ext1.ext1|E1_drop|chatterbox|craw|P1\endcsname{300}
\expandafter\def\csname cv@ext1.ext1|E1_drop|chatterbox|craw|P2\endcsname{0}
\expandafter\def\csname cvlo@ext1.ext1|E1_drop|chatterbox|craw|P2\endcsname{0}
\expandafter\def\csname cvhi@ext1.ext1|E1_drop|chatterbox|craw|P2\endcsname{0}
\expandafter\def\csname cvd@ext1.ext1|E1_drop|chatterbox|craw|P2\endcsname{300}
\expandafter\def\csname cv@ext1.ext1|E1_drop|chatterbox|craw|P3\endcsname{0}
\expandafter\def\csname cvlo@ext1.ext1|E1_drop|chatterbox|craw|P3\endcsname{0}
\expandafter\def\csname cvhi@ext1.ext1|E1_drop|chatterbox|craw|P3\endcsname{0}
\expandafter\def\csname cvd@ext1.ext1|E1_drop|chatterbox|craw|P3\endcsname{300}
\expandafter\def\csname cv@ext1.ext1|E1_drop|chatterbox|craw|P4a\endcsname{0.0033}
\expandafter\def\csname cvlo@ext1.ext1|E1_drop|chatterbox|craw|P4a\endcsname{0}
\expandafter\def\csname cvhi@ext1.ext1|E1_drop|chatterbox|craw|P4a\endcsname{0.0101}
\expandafter\def\csname cvd@ext1.ext1|E1_drop|chatterbox|craw|P4a\endcsname{300}
\expandafter\def\csname cv@ext1.ext1|E1_drop|chatterbox|perth|P1\endcsname{0}
\expandafter\def\csname cvlo@ext1.ext1|E1_drop|chatterbox|perth|P1\endcsname{0}
\expandafter\def\csname cvhi@ext1.ext1|E1_drop|chatterbox|perth|P1\endcsname{0}
\expandafter\def\csname cvd@ext1.ext1|E1_drop|chatterbox|perth|P1\endcsname{300}
\expandafter\def\csname cv@ext1.ext1|E1_drop|chatterbox|perth|P2\endcsname{0.06}
\expandafter\def\csname cvlo@ext1.ext1|E1_drop|chatterbox|perth|P2\endcsname{0.0365}
\expandafter\def\csname cvhi@ext1.ext1|E1_drop|chatterbox|perth|P2\endcsname{0.0858}
\expandafter\def\csname cvd@ext1.ext1|E1_drop|chatterbox|perth|P2\endcsname{300}
\expandafter\def\csname cv@ext1.ext1|E1_drop|chatterbox|perth|P3\endcsname{0.0833}
\expandafter\def\csname cvlo@ext1.ext1|E1_drop|chatterbox|perth|P3\endcsname{0.0441}
\expandafter\def\csname cvhi@ext1.ext1|E1_drop|chatterbox|perth|P3\endcsname{0.131}
\expandafter\def\csname cvd@ext1.ext1|E1_drop|chatterbox|perth|P3\endcsname{300}
\expandafter\def\csname cv@ext1.ext1|E1_drop|chatterbox|perth|P4a\endcsname{0.787}
\expandafter\def\csname cvlo@ext1.ext1|E1_drop|chatterbox|perth|P4a\endcsname{0.716}
\expandafter\def\csname cvhi@ext1.ext1|E1_drop|chatterbox|perth|P4a\endcsname{0.856}
\expandafter\def\csname cvd@ext1.ext1|E1_drop|chatterbox|perth|P4a\endcsname{300}
\expandafter\def\csname cv@ext1.ext1|E1_drop|chatterbox|timbre|P1\endcsname{0.0033}
\expandafter\def\csname cvlo@ext1.ext1|E1_drop|chatterbox|timbre|P1\endcsname{0}
\expandafter\def\csname cvhi@ext1.ext1|E1_drop|chatterbox|timbre|P1\endcsname{0.0101}
\expandafter\def\csname cvd@ext1.ext1|E1_drop|chatterbox|timbre|P1\endcsname{300}
\expandafter\def\csname cv@ext1.ext1|E1_drop|chatterbox|timbre|P2\endcsname{0.08}
\expandafter\def\csname cvlo@ext1.ext1|E1_drop|chatterbox|timbre|P2\endcsname{0.0468}
\expandafter\def\csname cvhi@ext1.ext1|E1_drop|chatterbox|timbre|P2\endcsname{0.114}
\expandafter\def\csname cvd@ext1.ext1|E1_drop|chatterbox|timbre|P2\endcsname{300}
\expandafter\def\csname cv@ext1.ext1|E1_drop|chatterbox|timbre|P3\endcsname{0.47}
\expandafter\def\csname cvlo@ext1.ext1|E1_drop|chatterbox|timbre|P3\endcsname{0.416}
\expandafter\def\csname cvhi@ext1.ext1|E1_drop|chatterbox|timbre|P3\endcsname{0.521}
\expandafter\def\csname cvd@ext1.ext1|E1_drop|chatterbox|timbre|P3\endcsname{300}
\expandafter\def\csname cv@ext1.ext1|E1_drop|chatterbox|timbre|P4a\endcsname{0.727}
\expandafter\def\csname cvlo@ext1.ext1|E1_drop|chatterbox|timbre|P4a\endcsname{0.683}
\expandafter\def\csname cvhi@ext1.ext1|E1_drop|chatterbox|timbre|P4a\endcsname{0.767}
\expandafter\def\csname cvd@ext1.ext1|E1_drop|chatterbox|timbre|P4a\endcsname{300}
\expandafter\def\csname cv@ext1.ext1|E1_drop|cosyvoice2|audioseal_base|P1\endcsname{0.95}
\expandafter\def\csname cvlo@ext1.ext1|E1_drop|cosyvoice2|audioseal_base|P1\endcsname{0.924}
\expandafter\def\csname cvhi@ext1.ext1|E1_drop|cosyvoice2|audioseal_base|P1\endcsname{0.973}
\expandafter\def\csname cvd@ext1.ext1|E1_drop|cosyvoice2|audioseal_base|P1\endcsname{300}
\expandafter\def\csname cv@ext1.ext1|E1_drop|cosyvoice2|audioseal_base|P2\endcsname{0.683}
\expandafter\def\csname cvlo@ext1.ext1|E1_drop|cosyvoice2|audioseal_base|P2\endcsname{0.622}
\expandafter\def\csname cvhi@ext1.ext1|E1_drop|cosyvoice2|audioseal_base|P2\endcsname{0.743}
\expandafter\def\csname cvd@ext1.ext1|E1_drop|cosyvoice2|audioseal_base|P2\endcsname{300}
\expandafter\def\csname cv@ext1.ext1|E1_drop|cosyvoice2|audioseal_base|P3\endcsname{0.927}
\expandafter\def\csname cvlo@ext1.ext1|E1_drop|cosyvoice2|audioseal_base|P3\endcsname{0.896}
\expandafter\def\csname cvhi@ext1.ext1|E1_drop|cosyvoice2|audioseal_base|P3\endcsname{0.954}
\expandafter\def\csname cvd@ext1.ext1|E1_drop|cosyvoice2|audioseal_base|P3\endcsname{300}
\expandafter\def\csname cv@ext1.ext1|E1_drop|cosyvoice2|audioseal_base|P4a\endcsname{1}
\expandafter\def\csname cvlo@ext1.ext1|E1_drop|cosyvoice2|audioseal_base|P4a\endcsname{1}
\expandafter\def\csname cvhi@ext1.ext1|E1_drop|cosyvoice2|audioseal_base|P4a\endcsname{1}
\expandafter\def\csname cvd@ext1.ext1|E1_drop|cosyvoice2|audioseal_base|P4a\endcsname{300}
\expandafter\def\csname cv@ext1.ext1|E1_drop|cosyvoice2|aware|P1\endcsname{0.117}
\expandafter\def\csname cvlo@ext1.ext1|E1_drop|cosyvoice2|aware|P1\endcsname{0.08}
\expandafter\def\csname cvhi@ext1.ext1|E1_drop|cosyvoice2|aware|P1\endcsname{0.158}
\expandafter\def\csname cvd@ext1.ext1|E1_drop|cosyvoice2|aware|P1\endcsname{300}
\expandafter\def\csname cv@ext1.ext1|E1_drop|cosyvoice2|aware|P2\endcsname{0.157}
\expandafter\def\csname cvlo@ext1.ext1|E1_drop|cosyvoice2|aware|P2\endcsname{0.108}
\expandafter\def\csname cvhi@ext1.ext1|E1_drop|cosyvoice2|aware|P2\endcsname{0.209}
\expandafter\def\csname cvd@ext1.ext1|E1_drop|cosyvoice2|aware|P2\endcsname{300}
\expandafter\def\csname cv@ext1.ext1|E1_drop|cosyvoice2|aware|P3\endcsname{0.303}
\expandafter\def\csname cvlo@ext1.ext1|E1_drop|cosyvoice2|aware|P3\endcsname{0.239}
\expandafter\def\csname cvhi@ext1.ext1|E1_drop|cosyvoice2|aware|P3\endcsname{0.368}
\expandafter\def\csname cvd@ext1.ext1|E1_drop|cosyvoice2|aware|P3\endcsname{300}
\expandafter\def\csname cv@ext1.ext1|E1_drop|cosyvoice2|aware|P4a\endcsname{0.867}
\expandafter\def\csname cvlo@ext1.ext1|E1_drop|cosyvoice2|aware|P4a\endcsname{0.825}
\expandafter\def\csname cvhi@ext1.ext1|E1_drop|cosyvoice2|aware|P4a\endcsname{0.905}
\expandafter\def\csname cvd@ext1.ext1|E1_drop|cosyvoice2|aware|P4a\endcsname{300}
\expandafter\def\csname cv@ext1.ext1|E1_drop|cosyvoice2|craw|P1\endcsname{0}
\expandafter\def\csname cvlo@ext1.ext1|E1_drop|cosyvoice2|craw|P1\endcsname{0}
\expandafter\def\csname cvhi@ext1.ext1|E1_drop|cosyvoice2|craw|P1\endcsname{0}
\expandafter\def\csname cvd@ext1.ext1|E1_drop|cosyvoice2|craw|P1\endcsname{300}
\expandafter\def\csname cv@ext1.ext1|E1_drop|cosyvoice2|craw|P2\endcsname{0}
\expandafter\def\csname cvlo@ext1.ext1|E1_drop|cosyvoice2|craw|P2\endcsname{0}
\expandafter\def\csname cvhi@ext1.ext1|E1_drop|cosyvoice2|craw|P2\endcsname{0}
\expandafter\def\csname cvd@ext1.ext1|E1_drop|cosyvoice2|craw|P2\endcsname{300}
\expandafter\def\csname cv@ext1.ext1|E1_drop|cosyvoice2|craw|P3\endcsname{0}
\expandafter\def\csname cvlo@ext1.ext1|E1_drop|cosyvoice2|craw|P3\endcsname{0}
\expandafter\def\csname cvhi@ext1.ext1|E1_drop|cosyvoice2|craw|P3\endcsname{0}
\expandafter\def\csname cvd@ext1.ext1|E1_drop|cosyvoice2|craw|P3\endcsname{300}
\expandafter\def\csname cv@ext1.ext1|E1_drop|cosyvoice2|craw|P4a\endcsname{0.01}
\expandafter\def\csname cvlo@ext1.ext1|E1_drop|cosyvoice2|craw|P4a\endcsname{0}
\expandafter\def\csname cvhi@ext1.ext1|E1_drop|cosyvoice2|craw|P4a\endcsname{0.0232}
\expandafter\def\csname cvd@ext1.ext1|E1_drop|cosyvoice2|craw|P4a\endcsname{300}
\expandafter\def\csname cv@ext1.ext1|E1_drop|cosyvoice2|perth|P1\endcsname{0}
\expandafter\def\csname cvlo@ext1.ext1|E1_drop|cosyvoice2|perth|P1\endcsname{0}
\expandafter\def\csname cvhi@ext1.ext1|E1_drop|cosyvoice2|perth|P1\endcsname{0}
\expandafter\def\csname cvd@ext1.ext1|E1_drop|cosyvoice2|perth|P1\endcsname{300}
\expandafter\def\csname cv@ext1.ext1|E1_drop|cosyvoice2|perth|P2\endcsname{0.0367}
\expandafter\def\csname cvlo@ext1.ext1|E1_drop|cosyvoice2|perth|P2\endcsname{0.0169}
\expandafter\def\csname cvhi@ext1.ext1|E1_drop|cosyvoice2|perth|P2\endcsname{0.0581}
\expandafter\def\csname cvd@ext1.ext1|E1_drop|cosyvoice2|perth|P2\endcsname{300}
\expandafter\def\csname cv@ext1.ext1|E1_drop|cosyvoice2|perth|P3\endcsname{0.133}
\expandafter\def\csname cvlo@ext1.ext1|E1_drop|cosyvoice2|perth|P3\endcsname{0.0831}
\expandafter\def\csname cvhi@ext1.ext1|E1_drop|cosyvoice2|perth|P3\endcsname{0.187}
\expandafter\def\csname cvd@ext1.ext1|E1_drop|cosyvoice2|perth|P3\endcsname{300}
\expandafter\def\csname cv@ext1.ext1|E1_drop|cosyvoice2|perth|P4a\endcsname{0.903}
\expandafter\def\csname cvlo@ext1.ext1|E1_drop|cosyvoice2|perth|P4a\endcsname{0.858}
\expandafter\def\csname cvhi@ext1.ext1|E1_drop|cosyvoice2|perth|P4a\endcsname{0.944}
\expandafter\def\csname cvd@ext1.ext1|E1_drop|cosyvoice2|perth|P4a\endcsname{300}
\expandafter\def\csname cv@ext1.ext1|E1_drop|cosyvoice2|timbre|P1\endcsname{0.02}
\expandafter\def\csname cvlo@ext1.ext1|E1_drop|cosyvoice2|timbre|P1\endcsname{0.0034}
\expandafter\def\csname cvhi@ext1.ext1|E1_drop|cosyvoice2|timbre|P1\endcsname{0.0375}
\expandafter\def\csname cvd@ext1.ext1|E1_drop|cosyvoice2|timbre|P1\endcsname{300}
\expandafter\def\csname cv@ext1.ext1|E1_drop|cosyvoice2|timbre|P2\endcsname{0.103}
\expandafter\def\csname cvlo@ext1.ext1|E1_drop|cosyvoice2|timbre|P2\endcsname{0.0673}
\expandafter\def\csname cvhi@ext1.ext1|E1_drop|cosyvoice2|timbre|P2\endcsname{0.14}
\expandafter\def\csname cvd@ext1.ext1|E1_drop|cosyvoice2|timbre|P2\endcsname{300}
\expandafter\def\csname cv@ext1.ext1|E1_drop|cosyvoice2|timbre|P3\endcsname{0.433}
\expandafter\def\csname cvlo@ext1.ext1|E1_drop|cosyvoice2|timbre|P3\endcsname{0.379}
\expandafter\def\csname cvhi@ext1.ext1|E1_drop|cosyvoice2|timbre|P3\endcsname{0.49}
\expandafter\def\csname cvd@ext1.ext1|E1_drop|cosyvoice2|timbre|P3\endcsname{300}
\expandafter\def\csname cv@ext1.ext1|E1_drop|cosyvoice2|timbre|P4a\endcsname{0.733}
\expandafter\def\csname cvlo@ext1.ext1|E1_drop|cosyvoice2|timbre|P4a\endcsname{0.686}
\expandafter\def\csname cvhi@ext1.ext1|E1_drop|cosyvoice2|timbre|P4a\endcsname{0.779}
\expandafter\def\csname cvd@ext1.ext1|E1_drop|cosyvoice2|timbre|P4a\endcsname{300}
\expandafter\def\csname cv@ext1.ext1|E1_drop|f5tts|audioseal_base|P1\endcsname{0.956}
\expandafter\def\csname cvlo@ext1.ext1|E1_drop|f5tts|audioseal_base|P1\endcsname{0.93}
\expandafter\def\csname cvhi@ext1.ext1|E1_drop|f5tts|audioseal_base|P1\endcsname{0.98}
\expandafter\def\csname cvd@ext1.ext1|E1_drop|f5tts|audioseal_base|P1\endcsname{298}
\expandafter\def\csname cv@ext1.ext1|E1_drop|f5tts|audioseal_base|P2\endcsname{0.913}
\expandafter\def\csname cvlo@ext1.ext1|E1_drop|f5tts|audioseal_base|P2\endcsname{0.88}
\expandafter\def\csname cvhi@ext1.ext1|E1_drop|f5tts|audioseal_base|P2\endcsname{0.943}
\expandafter\def\csname cvd@ext1.ext1|E1_drop|f5tts|audioseal_base|P2\endcsname{298}
\expandafter\def\csname cv@ext1.ext1|E1_drop|f5tts|audioseal_base|P3\endcsname{0.98}
\expandafter\def\csname cvlo@ext1.ext1|E1_drop|f5tts|audioseal_base|P3\endcsname{0.963}
\expandafter\def\csname cvhi@ext1.ext1|E1_drop|f5tts|audioseal_base|P3\endcsname{0.993}
\expandafter\def\csname cvd@ext1.ext1|E1_drop|f5tts|audioseal_base|P3\endcsname{298}
\expandafter\def\csname cv@ext1.ext1|E1_drop|f5tts|audioseal_base|P4a\endcsname{0.997}
\expandafter\def\csname cvlo@ext1.ext1|E1_drop|f5tts|audioseal_base|P4a\endcsname{0.99}
\expandafter\def\csname cvhi@ext1.ext1|E1_drop|f5tts|audioseal_base|P4a\endcsname{1}
\expandafter\def\csname cvd@ext1.ext1|E1_drop|f5tts|audioseal_base|P4a\endcsname{298}
\expandafter\def\csname cv@ext1.ext1|E1_drop|f5tts|aware|P1\endcsname{0.158}
\expandafter\def\csname cvlo@ext1.ext1|E1_drop|f5tts|aware|P1\endcsname{0.117}
\expandafter\def\csname cvhi@ext1.ext1|E1_drop|f5tts|aware|P1\endcsname{0.202}
\expandafter\def\csname cvd@ext1.ext1|E1_drop|f5tts|aware|P1\endcsname{298}
\expandafter\def\csname cv@ext1.ext1|E1_drop|f5tts|aware|P2\endcsname{0.201}
\expandafter\def\csname cvlo@ext1.ext1|E1_drop|f5tts|aware|P2\endcsname{0.148}
\expandafter\def\csname cvhi@ext1.ext1|E1_drop|f5tts|aware|P2\endcsname{0.26}
\expandafter\def\csname cvd@ext1.ext1|E1_drop|f5tts|aware|P2\endcsname{298}
\expandafter\def\csname cv@ext1.ext1|E1_drop|f5tts|aware|P3\endcsname{0.359}
\expandafter\def\csname cvlo@ext1.ext1|E1_drop|f5tts|aware|P3\endcsname{0.301}
\expandafter\def\csname cvhi@ext1.ext1|E1_drop|f5tts|aware|P3\endcsname{0.419}
\expandafter\def\csname cvd@ext1.ext1|E1_drop|f5tts|aware|P3\endcsname{298}
\expandafter\def\csname cv@ext1.ext1|E1_drop|f5tts|aware|P4a\endcsname{0.896}
\expandafter\def\csname cvlo@ext1.ext1|E1_drop|f5tts|aware|P4a\endcsname{0.857}
\expandafter\def\csname cvhi@ext1.ext1|E1_drop|f5tts|aware|P4a\endcsname{0.932}
\expandafter\def\csname cvd@ext1.ext1|E1_drop|f5tts|aware|P4a\endcsname{298}
\expandafter\def\csname cv@ext1.ext1|E1_drop|f5tts|craw|P1\endcsname{0.0034}
\expandafter\def\csname cvlo@ext1.ext1|E1_drop|f5tts|craw|P1\endcsname{0}
\expandafter\def\csname cvhi@ext1.ext1|E1_drop|f5tts|craw|P1\endcsname{0.0102}
\expandafter\def\csname cvd@ext1.ext1|E1_drop|f5tts|craw|P1\endcsname{298}
\expandafter\def\csname cv@ext1.ext1|E1_drop|f5tts|craw|P2\endcsname{0}
\expandafter\def\csname cvlo@ext1.ext1|E1_drop|f5tts|craw|P2\endcsname{0}
\expandafter\def\csname cvhi@ext1.ext1|E1_drop|f5tts|craw|P2\endcsname{0}
\expandafter\def\csname cvd@ext1.ext1|E1_drop|f5tts|craw|P2\endcsname{298}
\expandafter\def\csname cv@ext1.ext1|E1_drop|f5tts|craw|P3\endcsname{0}
\expandafter\def\csname cvlo@ext1.ext1|E1_drop|f5tts|craw|P3\endcsname{-0.0101}
\expandafter\def\csname cvhi@ext1.ext1|E1_drop|f5tts|craw|P3\endcsname{0.01}
\expandafter\def\csname cvd@ext1.ext1|E1_drop|f5tts|craw|P3\endcsname{298}
\expandafter\def\csname cv@ext1.ext1|E1_drop|f5tts|craw|P4a\endcsname{0.0268}
\expandafter\def\csname cvlo@ext1.ext1|E1_drop|f5tts|craw|P4a\endcsname{0.0067}
\expandafter\def\csname cvhi@ext1.ext1|E1_drop|f5tts|craw|P4a\endcsname{0.0503}
\expandafter\def\csname cvd@ext1.ext1|E1_drop|f5tts|craw|P4a\endcsname{298}
\expandafter\def\csname cv@ext1.ext1|E1_drop|f5tts|perth|P1\endcsname{0.0906}
\expandafter\def\csname cvlo@ext1.ext1|E1_drop|f5tts|perth|P1\endcsname{0.057}
\expandafter\def\csname cvhi@ext1.ext1|E1_drop|f5tts|perth|P1\endcsname{0.126}
\expandafter\def\csname cvd@ext1.ext1|E1_drop|f5tts|perth|P1\endcsname{298}
\expandafter\def\csname cv@ext1.ext1|E1_drop|f5tts|perth|P2\endcsname{0.393}
\expandafter\def\csname cvlo@ext1.ext1|E1_drop|f5tts|perth|P2\endcsname{0.331}
\expandafter\def\csname cvhi@ext1.ext1|E1_drop|f5tts|perth|P2\endcsname{0.456}
\expandafter\def\csname cvd@ext1.ext1|E1_drop|f5tts|perth|P2\endcsname{298}
\expandafter\def\csname cv@ext1.ext1|E1_drop|f5tts|perth|P3\endcsname{0.178}
\expandafter\def\csname cvlo@ext1.ext1|E1_drop|f5tts|perth|P3\endcsname{0.119}
\expandafter\def\csname cvhi@ext1.ext1|E1_drop|f5tts|perth|P3\endcsname{0.241}
\expandafter\def\csname cvd@ext1.ext1|E1_drop|f5tts|perth|P3\endcsname{298}
\expandafter\def\csname cv@ext1.ext1|E1_drop|f5tts|perth|P4a\endcsname{0.768}
\expandafter\def\csname cvlo@ext1.ext1|E1_drop|f5tts|perth|P4a\endcsname{0.698}
\expandafter\def\csname cvhi@ext1.ext1|E1_drop|f5tts|perth|P4a\endcsname{0.842}
\expandafter\def\csname cvd@ext1.ext1|E1_drop|f5tts|perth|P4a\endcsname{298}
\expandafter\def\csname cv@ext1.ext1|E1_drop|f5tts|timbre|P1\endcsname{0.0235}
\expandafter\def\csname cvlo@ext1.ext1|E1_drop|f5tts|timbre|P1\endcsname{0.0068}
\expandafter\def\csname cvhi@ext1.ext1|E1_drop|f5tts|timbre|P1\endcsname{0.0407}
\expandafter\def\csname cvd@ext1.ext1|E1_drop|f5tts|timbre|P1\endcsname{298}
\expandafter\def\csname cv@ext1.ext1|E1_drop|f5tts|timbre|P2\endcsname{0.181}
\expandafter\def\csname cvlo@ext1.ext1|E1_drop|f5tts|timbre|P2\endcsname{0.139}
\expandafter\def\csname cvhi@ext1.ext1|E1_drop|f5tts|timbre|P2\endcsname{0.227}
\expandafter\def\csname cvd@ext1.ext1|E1_drop|f5tts|timbre|P2\endcsname{298}
\expandafter\def\csname cv@ext1.ext1|E1_drop|f5tts|timbre|P3\endcsname{0.513}
\expandafter\def\csname cvlo@ext1.ext1|E1_drop|f5tts|timbre|P3\endcsname{0.459}
\expandafter\def\csname cvhi@ext1.ext1|E1_drop|f5tts|timbre|P3\endcsname{0.572}
\expandafter\def\csname cvd@ext1.ext1|E1_drop|f5tts|timbre|P3\endcsname{298}
\expandafter\def\csname cv@ext1.ext1|E1_drop|f5tts|timbre|P4a\endcsname{0.745}
\expandafter\def\csname cvlo@ext1.ext1|E1_drop|f5tts|timbre|P4a\endcsname{0.7}
\expandafter\def\csname cvhi@ext1.ext1|E1_drop|f5tts|timbre|P4a\endcsname{0.788}
\expandafter\def\csname cvd@ext1.ext1|E1_drop|f5tts|timbre|P4a\endcsname{298}
\expandafter\def\csname cv@ext1.ext1|E1_families_with_boundary|chatterbox\endcsname{['AWARE', 'AudioSeal', 'Perth']}
\expandafter\def\csname cvn@ext1.ext1|E1_families_with_boundary|chatterbox\endcsname{3}
\expandafter\def\csname cvd@ext1.ext1|E1_families_with_boundary|chatterbox\endcsname{5}
\expandafter\def\csname cv@ext1.ext1|E1_families_with_boundary|cosyvoice2\endcsname{['AWARE', 'AudioSeal', 'Perth']}
\expandafter\def\csname cvn@ext1.ext1|E1_families_with_boundary|cosyvoice2\endcsname{3}
\expandafter\def\csname cvd@ext1.ext1|E1_families_with_boundary|cosyvoice2\endcsname{5}
\expandafter\def\csname cv@ext1.ext1|E1_families_with_boundary|f5tts\endcsname{['AWARE', 'AudioSeal', 'Perth']}
\expandafter\def\csname cvn@ext1.ext1|E1_families_with_boundary|f5tts\endcsname{3}
\expandafter\def\csname cvd@ext1.ext1|E1_families_with_boundary|f5tts\endcsname{5}
\expandafter\def\csname cv@ext1.ext1|E2_detection_condition|chatterbox|payload16|audioseal_base_a0.5\endcsname{False}
\expandafter\def\csname cvd@ext1.ext1|E2_detection_condition|chatterbox|payload16|audioseal_base_a0.5\endcsname{300}
\expandafter\def\csname cv@ext1.ext1|E2_detection_condition|chatterbox|payload16|audioseal_streaming_a0.5\endcsname{False}
\expandafter\def\csname cvd@ext1.ext1|E2_detection_condition|chatterbox|payload16|audioseal_streaming_a0.5\endcsname{300}
\expandafter\def\csname cv@ext1.ext1|E2_detection_condition|chatterbox|payload20|aware_tol9\endcsname{False}
\expandafter\def\csname cvd@ext1.ext1|E2_detection_condition|chatterbox|payload20|aware_tol9\endcsname{300}
\expandafter\def\csname cv@ext1.ext1|E2_detection_condition|chatterbox|presence|audioseal_base\endcsname{False}
\expandafter\def\csname cvd@ext1.ext1|E2_detection_condition|chatterbox|presence|audioseal_base\endcsname{300}
\expandafter\def\csname cv@ext1.ext1|E2_detection_condition|chatterbox|presence|audioseal_streaming_a0.5\endcsname{False}
\expandafter\def\csname cvd@ext1.ext1|E2_detection_condition|chatterbox|presence|audioseal_streaming_a0.5\endcsname{300}
\expandafter\def\csname cv@ext1.ext1|E2_detection_condition|chatterbox|presence|aware_tol9\endcsname{False}
\expandafter\def\csname cvd@ext1.ext1|E2_detection_condition|chatterbox|presence|aware_tol9\endcsname{300}
\expandafter\def\csname cv@ext1.ext1|E2_detection_condition|chatterbox|presence|perth\endcsname{False}
\expandafter\def\csname cvd@ext1.ext1|E2_detection_condition|chatterbox|presence|perth\endcsname{300}
\expandafter\def\csname cv@ext1.ext1|E2_detection_condition|cosyvoice2|payload16|audioseal_base_a0.5\endcsname{False}
\expandafter\def\csname cvd@ext1.ext1|E2_detection_condition|cosyvoice2|payload16|audioseal_base_a0.5\endcsname{300}
\expandafter\def\csname cv@ext1.ext1|E2_detection_condition|cosyvoice2|payload16|audioseal_streaming_a0.5\endcsname{False}
\expandafter\def\csname cvd@ext1.ext1|E2_detection_condition|cosyvoice2|payload16|audioseal_streaming_a0.5\endcsname{300}
\expandafter\def\csname cv@ext1.ext1|E2_detection_condition|cosyvoice2|payload20|aware_tol9\endcsname{False}
\expandafter\def\csname cvd@ext1.ext1|E2_detection_condition|cosyvoice2|payload20|aware_tol9\endcsname{300}
\expandafter\def\csname cv@ext1.ext1|E2_detection_condition|cosyvoice2|presence|audioseal_base\endcsname{False}
\expandafter\def\csname cvd@ext1.ext1|E2_detection_condition|cosyvoice2|presence|audioseal_base\endcsname{300}
\expandafter\def\csname cv@ext1.ext1|E2_detection_condition|cosyvoice2|presence|audioseal_streaming_a0.5\endcsname{False}
\expandafter\def\csname cvd@ext1.ext1|E2_detection_condition|cosyvoice2|presence|audioseal_streaming_a0.5\endcsname{300}
\expandafter\def\csname cv@ext1.ext1|E2_detection_condition|cosyvoice2|presence|aware_tol9\endcsname{False}
\expandafter\def\csname cvd@ext1.ext1|E2_detection_condition|cosyvoice2|presence|aware_tol9\endcsname{300}
\expandafter\def\csname cv@ext1.ext1|E2_detection_condition|cosyvoice2|presence|perth\endcsname{False}
\expandafter\def\csname cvd@ext1.ext1|E2_detection_condition|cosyvoice2|presence|perth\endcsname{300}
\expandafter\def\csname cv@ext1.ext1|E2_detection_condition|f5tts|payload16|audioseal_base_a0.5\endcsname{False}
\expandafter\def\csname cvd@ext1.ext1|E2_detection_condition|f5tts|payload16|audioseal_base_a0.5\endcsname{298}
\expandafter\def\csname cv@ext1.ext1|E2_detection_condition|f5tts|payload16|audioseal_streaming_a0.5\endcsname{False}
\expandafter\def\csname cvd@ext1.ext1|E2_detection_condition|f5tts|payload16|audioseal_streaming_a0.5\endcsname{298}
\expandafter\def\csname cv@ext1.ext1|E2_detection_condition|f5tts|payload20|aware_tol9\endcsname{False}
\expandafter\def\csname cvd@ext1.ext1|E2_detection_condition|f5tts|payload20|aware_tol9\endcsname{298}
\expandafter\def\csname cv@ext1.ext1|E2_detection_condition|f5tts|presence|audioseal_base\endcsname{False}
\expandafter\def\csname cvd@ext1.ext1|E2_detection_condition|f5tts|presence|audioseal_base\endcsname{298}
\expandafter\def\csname cv@ext1.ext1|E2_detection_condition|f5tts|presence|audioseal_streaming_a0.5\endcsname{False}
\expandafter\def\csname cvd@ext1.ext1|E2_detection_condition|f5tts|presence|audioseal_streaming_a0.5\endcsname{298}
\expandafter\def\csname cv@ext1.ext1|E2_detection_condition|f5tts|presence|aware_tol9\endcsname{False}
\expandafter\def\csname cvd@ext1.ext1|E2_detection_condition|f5tts|presence|aware_tol9\endcsname{298}
\expandafter\def\csname cv@ext1.ext1|E2_detection_condition|f5tts|presence|perth\endcsname{False}
\expandafter\def\csname cvd@ext1.ext1|E2_detection_condition|f5tts|presence|perth\endcsname{298}
\expandafter\def\csname cv@ext1.ext1|E3|chatterbox\endcsname{replicates}
\expandafter\def\csname cvn@ext1.ext1|E3|chatterbox\endcsname{0}
\expandafter\def\csname cvd@ext1.ext1|E3|chatterbox\endcsname{7}
\expandafter\def\csname cv@ext1.ext1|E3|cosyvoice2\endcsname{replicates}
\expandafter\def\csname cvn@ext1.ext1|E3|cosyvoice2\endcsname{0}
\expandafter\def\csname cvd@ext1.ext1|E3|cosyvoice2\endcsname{7}
\expandafter\def\csname cv@ext1.ext1|E3|f5tts\endcsname{replicates}
\expandafter\def\csname cvn@ext1.ext1|E3|f5tts\endcsname{0}
\expandafter\def\csname cvd@ext1.ext1|E3|f5tts\endcsname{7}
\expandafter\def\csname cv@ext1.ext1|det_calibrated|audioseal_base_a0.5|payload16|chatterbox|C0\endcsname{1}
\expandafter\def\csname cvlo@ext1.ext1|det_calibrated|audioseal_base_a0.5|payload16|chatterbox|C0\endcsname{1}
\expandafter\def\csname cvhi@ext1.ext1|det_calibrated|audioseal_base_a0.5|payload16|chatterbox|C0\endcsname{1}
\expandafter\def\csname cvn@ext1.ext1|det_calibrated|audioseal_base_a0.5|payload16|chatterbox|C0\endcsname{300}
\expandafter\def\csname cvd@ext1.ext1|det_calibrated|audioseal_base_a0.5|payload16|chatterbox|C0\endcsname{300}
\expandafter\def\csname cv@ext1.ext1|det_calibrated|audioseal_base_a0.5|payload16|chatterbox|P1\endcsname{0.0033}
\expandafter\def\csname cvlo@ext1.ext1|det_calibrated|audioseal_base_a0.5|payload16|chatterbox|P1\endcsname{0}
\expandafter\def\csname cvhi@ext1.ext1|det_calibrated|audioseal_base_a0.5|payload16|chatterbox|P1\endcsname{0.0101}
\expandafter\def\csname cvn@ext1.ext1|det_calibrated|audioseal_base_a0.5|payload16|chatterbox|P1\endcsname{1}
\expandafter\def\csname cvd@ext1.ext1|det_calibrated|audioseal_base_a0.5|payload16|chatterbox|P1\endcsname{300}
\expandafter\def\csname cv@ext1.ext1|det_calibrated|audioseal_base_a0.5|payload16|chatterbox|P1+A\endcsname{0}
\expandafter\def\csname cvlo@ext1.ext1|det_calibrated|audioseal_base_a0.5|payload16|chatterbox|P1+A\endcsname{0}
\expandafter\def\csname cvhi@ext1.ext1|det_calibrated|audioseal_base_a0.5|payload16|chatterbox|P1+A\endcsname{0}
\expandafter\def\csname cvn@ext1.ext1|det_calibrated|audioseal_base_a0.5|payload16|chatterbox|P1+A\endcsname{0}
\expandafter\def\csname cvd@ext1.ext1|det_calibrated|audioseal_base_a0.5|payload16|chatterbox|P1+A\endcsname{300}
\expandafter\def\csname cv@ext1.ext1|det_calibrated|audioseal_base_a0.5|payload16|chatterbox|P2\endcsname{0.527}
\expandafter\def\csname cvlo@ext1.ext1|det_calibrated|audioseal_base_a0.5|payload16|chatterbox|P2\endcsname{0.465}
\expandafter\def\csname cvhi@ext1.ext1|det_calibrated|audioseal_base_a0.5|payload16|chatterbox|P2\endcsname{0.588}
\expandafter\def\csname cvn@ext1.ext1|det_calibrated|audioseal_base_a0.5|payload16|chatterbox|P2\endcsname{158}
\expandafter\def\csname cvd@ext1.ext1|det_calibrated|audioseal_base_a0.5|payload16|chatterbox|P2\endcsname{300}
\expandafter\def\csname cv@ext1.ext1|det_calibrated|audioseal_base_a0.5|payload16|chatterbox|P2+A\endcsname{0}
\expandafter\def\csname cvlo@ext1.ext1|det_calibrated|audioseal_base_a0.5|payload16|chatterbox|P2+A\endcsname{0}
\expandafter\def\csname cvhi@ext1.ext1|det_calibrated|audioseal_base_a0.5|payload16|chatterbox|P2+A\endcsname{0}
\expandafter\def\csname cvn@ext1.ext1|det_calibrated|audioseal_base_a0.5|payload16|chatterbox|P2+A\endcsname{0}
\expandafter\def\csname cvd@ext1.ext1|det_calibrated|audioseal_base_a0.5|payload16|chatterbox|P2+A\endcsname{300}
\expandafter\def\csname cv@ext1.ext1|det_calibrated|audioseal_base_a0.5|payload16|chatterbox|P3\endcsname{0}
\expandafter\def\csname cvlo@ext1.ext1|det_calibrated|audioseal_base_a0.5|payload16|chatterbox|P3\endcsname{0}
\expandafter\def\csname cvhi@ext1.ext1|det_calibrated|audioseal_base_a0.5|payload16|chatterbox|P3\endcsname{0}
\expandafter\def\csname cvn@ext1.ext1|det_calibrated|audioseal_base_a0.5|payload16|chatterbox|P3\endcsname{0}
\expandafter\def\csname cvd@ext1.ext1|det_calibrated|audioseal_base_a0.5|payload16|chatterbox|P3\endcsname{300}
\expandafter\def\csname cv@ext1.ext1|det_calibrated|audioseal_base_a0.5|payload16|chatterbox|P3+A\endcsname{0}
\expandafter\def\csname cvlo@ext1.ext1|det_calibrated|audioseal_base_a0.5|payload16|chatterbox|P3+A\endcsname{0}
\expandafter\def\csname cvhi@ext1.ext1|det_calibrated|audioseal_base_a0.5|payload16|chatterbox|P3+A\endcsname{0}
\expandafter\def\csname cvn@ext1.ext1|det_calibrated|audioseal_base_a0.5|payload16|chatterbox|P3+A\endcsname{0}
\expandafter\def\csname cvd@ext1.ext1|det_calibrated|audioseal_base_a0.5|payload16|chatterbox|P3+A\endcsname{300}
\expandafter\def\csname cv@ext1.ext1|det_calibrated|audioseal_base_a0.5|payload16|chatterbox|P4a\endcsname{0}
\expandafter\def\csname cvlo@ext1.ext1|det_calibrated|audioseal_base_a0.5|payload16|chatterbox|P4a\endcsname{0}
\expandafter\def\csname cvhi@ext1.ext1|det_calibrated|audioseal_base_a0.5|payload16|chatterbox|P4a\endcsname{0}
\expandafter\def\csname cvn@ext1.ext1|det_calibrated|audioseal_base_a0.5|payload16|chatterbox|P4a\endcsname{0}
\expandafter\def\csname cvd@ext1.ext1|det_calibrated|audioseal_base_a0.5|payload16|chatterbox|P4a\endcsname{300}
\expandafter\def\csname cv@ext1.ext1|det_calibrated|audioseal_base_a0.5|payload16|chatterbox|P4a+A\endcsname{0}
\expandafter\def\csname cvlo@ext1.ext1|det_calibrated|audioseal_base_a0.5|payload16|chatterbox|P4a+A\endcsname{0}
\expandafter\def\csname cvhi@ext1.ext1|det_calibrated|audioseal_base_a0.5|payload16|chatterbox|P4a+A\endcsname{0}
\expandafter\def\csname cvn@ext1.ext1|det_calibrated|audioseal_base_a0.5|payload16|chatterbox|P4a+A\endcsname{0}
\expandafter\def\csname cvd@ext1.ext1|det_calibrated|audioseal_base_a0.5|payload16|chatterbox|P4a+A\endcsname{300}
\expandafter\def\csname cv@ext1.ext1|det_calibrated|audioseal_base_a0.5|payload16|cosyvoice2|C0\endcsname{1}
\expandafter\def\csname cvlo@ext1.ext1|det_calibrated|audioseal_base_a0.5|payload16|cosyvoice2|C0\endcsname{1}
\expandafter\def\csname cvhi@ext1.ext1|det_calibrated|audioseal_base_a0.5|payload16|cosyvoice2|C0\endcsname{1}
\expandafter\def\csname cvn@ext1.ext1|det_calibrated|audioseal_base_a0.5|payload16|cosyvoice2|C0\endcsname{300}
\expandafter\def\csname cvd@ext1.ext1|det_calibrated|audioseal_base_a0.5|payload16|cosyvoice2|C0\endcsname{300}
\expandafter\def\csname cv@ext1.ext1|det_calibrated|audioseal_base_a0.5|payload16|cosyvoice2|P1\endcsname{0}
\expandafter\def\csname cvlo@ext1.ext1|det_calibrated|audioseal_base_a0.5|payload16|cosyvoice2|P1\endcsname{0}
\expandafter\def\csname cvhi@ext1.ext1|det_calibrated|audioseal_base_a0.5|payload16|cosyvoice2|P1\endcsname{0}
\expandafter\def\csname cvn@ext1.ext1|det_calibrated|audioseal_base_a0.5|payload16|cosyvoice2|P1\endcsname{0}
\expandafter\def\csname cvd@ext1.ext1|det_calibrated|audioseal_base_a0.5|payload16|cosyvoice2|P1\endcsname{300}
\expandafter\def\csname cv@ext1.ext1|det_calibrated|audioseal_base_a0.5|payload16|cosyvoice2|P1+A\endcsname{0}
\expandafter\def\csname cvlo@ext1.ext1|det_calibrated|audioseal_base_a0.5|payload16|cosyvoice2|P1+A\endcsname{0}
\expandafter\def\csname cvhi@ext1.ext1|det_calibrated|audioseal_base_a0.5|payload16|cosyvoice2|P1+A\endcsname{0}
\expandafter\def\csname cvn@ext1.ext1|det_calibrated|audioseal_base_a0.5|payload16|cosyvoice2|P1+A\endcsname{0}
\expandafter\def\csname cvd@ext1.ext1|det_calibrated|audioseal_base_a0.5|payload16|cosyvoice2|P1+A\endcsname{300}
\expandafter\def\csname cv@ext1.ext1|det_calibrated|audioseal_base_a0.5|payload16|cosyvoice2|P2\endcsname{0.587}
\expandafter\def\csname cvlo@ext1.ext1|det_calibrated|audioseal_base_a0.5|payload16|cosyvoice2|P2\endcsname{0.53}
\expandafter\def\csname cvhi@ext1.ext1|det_calibrated|audioseal_base_a0.5|payload16|cosyvoice2|P2\endcsname{0.645}
\expandafter\def\csname cvn@ext1.ext1|det_calibrated|audioseal_base_a0.5|payload16|cosyvoice2|P2\endcsname{176}
\expandafter\def\csname cvd@ext1.ext1|det_calibrated|audioseal_base_a0.5|payload16|cosyvoice2|P2\endcsname{300}
\expandafter\def\csname cv@ext1.ext1|det_calibrated|audioseal_base_a0.5|payload16|cosyvoice2|P2+A\endcsname{0}
\expandafter\def\csname cvlo@ext1.ext1|det_calibrated|audioseal_base_a0.5|payload16|cosyvoice2|P2+A\endcsname{0}
\expandafter\def\csname cvhi@ext1.ext1|det_calibrated|audioseal_base_a0.5|payload16|cosyvoice2|P2+A\endcsname{0}
\expandafter\def\csname cvn@ext1.ext1|det_calibrated|audioseal_base_a0.5|payload16|cosyvoice2|P2+A\endcsname{0}
\expandafter\def\csname cvd@ext1.ext1|det_calibrated|audioseal_base_a0.5|payload16|cosyvoice2|P2+A\endcsname{300}
\expandafter\def\csname cv@ext1.ext1|det_calibrated|audioseal_base_a0.5|payload16|cosyvoice2|P3\endcsname{0}
\expandafter\def\csname cvlo@ext1.ext1|det_calibrated|audioseal_base_a0.5|payload16|cosyvoice2|P3\endcsname{0}
\expandafter\def\csname cvhi@ext1.ext1|det_calibrated|audioseal_base_a0.5|payload16|cosyvoice2|P3\endcsname{0}
\expandafter\def\csname cvn@ext1.ext1|det_calibrated|audioseal_base_a0.5|payload16|cosyvoice2|P3\endcsname{0}
\expandafter\def\csname cvd@ext1.ext1|det_calibrated|audioseal_base_a0.5|payload16|cosyvoice2|P3\endcsname{300}
\expandafter\def\csname cv@ext1.ext1|det_calibrated|audioseal_base_a0.5|payload16|cosyvoice2|P3+A\endcsname{0}
\expandafter\def\csname cvlo@ext1.ext1|det_calibrated|audioseal_base_a0.5|payload16|cosyvoice2|P3+A\endcsname{0}
\expandafter\def\csname cvhi@ext1.ext1|det_calibrated|audioseal_base_a0.5|payload16|cosyvoice2|P3+A\endcsname{0}
\expandafter\def\csname cvn@ext1.ext1|det_calibrated|audioseal_base_a0.5|payload16|cosyvoice2|P3+A\endcsname{0}
\expandafter\def\csname cvd@ext1.ext1|det_calibrated|audioseal_base_a0.5|payload16|cosyvoice2|P3+A\endcsname{300}
\expandafter\def\csname cv@ext1.ext1|det_calibrated|audioseal_base_a0.5|payload16|cosyvoice2|P4a\endcsname{0}
\expandafter\def\csname cvlo@ext1.ext1|det_calibrated|audioseal_base_a0.5|payload16|cosyvoice2|P4a\endcsname{0}
\expandafter\def\csname cvhi@ext1.ext1|det_calibrated|audioseal_base_a0.5|payload16|cosyvoice2|P4a\endcsname{0}
\expandafter\def\csname cvn@ext1.ext1|det_calibrated|audioseal_base_a0.5|payload16|cosyvoice2|P4a\endcsname{0}
\expandafter\def\csname cvd@ext1.ext1|det_calibrated|audioseal_base_a0.5|payload16|cosyvoice2|P4a\endcsname{300}
\expandafter\def\csname cv@ext1.ext1|det_calibrated|audioseal_base_a0.5|payload16|cosyvoice2|P4a+A\endcsname{0}
\expandafter\def\csname cvlo@ext1.ext1|det_calibrated|audioseal_base_a0.5|payload16|cosyvoice2|P4a+A\endcsname{0}
\expandafter\def\csname cvhi@ext1.ext1|det_calibrated|audioseal_base_a0.5|payload16|cosyvoice2|P4a+A\endcsname{0}
\expandafter\def\csname cvn@ext1.ext1|det_calibrated|audioseal_base_a0.5|payload16|cosyvoice2|P4a+A\endcsname{0}
\expandafter\def\csname cvd@ext1.ext1|det_calibrated|audioseal_base_a0.5|payload16|cosyvoice2|P4a+A\endcsname{300}
\expandafter\def\csname cv@ext1.ext1|det_calibrated|audioseal_base_a0.5|payload16|f5tts|C0\endcsname{1}
\expandafter\def\csname cvlo@ext1.ext1|det_calibrated|audioseal_base_a0.5|payload16|f5tts|C0\endcsname{1}
\expandafter\def\csname cvhi@ext1.ext1|det_calibrated|audioseal_base_a0.5|payload16|f5tts|C0\endcsname{1}
\expandafter\def\csname cvn@ext1.ext1|det_calibrated|audioseal_base_a0.5|payload16|f5tts|C0\endcsname{298}
\expandafter\def\csname cvd@ext1.ext1|det_calibrated|audioseal_base_a0.5|payload16|f5tts|C0\endcsname{298}
\expandafter\def\csname cv@ext1.ext1|det_calibrated|audioseal_base_a0.5|payload16|f5tts|P1\endcsname{0}
\expandafter\def\csname cvlo@ext1.ext1|det_calibrated|audioseal_base_a0.5|payload16|f5tts|P1\endcsname{0}
\expandafter\def\csname cvhi@ext1.ext1|det_calibrated|audioseal_base_a0.5|payload16|f5tts|P1\endcsname{0}
\expandafter\def\csname cvn@ext1.ext1|det_calibrated|audioseal_base_a0.5|payload16|f5tts|P1\endcsname{0}
\expandafter\def\csname cvd@ext1.ext1|det_calibrated|audioseal_base_a0.5|payload16|f5tts|P1\endcsname{298}
\expandafter\def\csname cv@ext1.ext1|det_calibrated|audioseal_base_a0.5|payload16|f5tts|P1+A\endcsname{0}
\expandafter\def\csname cvlo@ext1.ext1|det_calibrated|audioseal_base_a0.5|payload16|f5tts|P1+A\endcsname{0}
\expandafter\def\csname cvhi@ext1.ext1|det_calibrated|audioseal_base_a0.5|payload16|f5tts|P1+A\endcsname{0}
\expandafter\def\csname cvn@ext1.ext1|det_calibrated|audioseal_base_a0.5|payload16|f5tts|P1+A\endcsname{0}
\expandafter\def\csname cvd@ext1.ext1|det_calibrated|audioseal_base_a0.5|payload16|f5tts|P1+A\endcsname{298}
\expandafter\def\csname cv@ext1.ext1|det_calibrated|audioseal_base_a0.5|payload16|f5tts|P2\endcsname{0.48}
\expandafter\def\csname cvlo@ext1.ext1|det_calibrated|audioseal_base_a0.5|payload16|f5tts|P2\endcsname{0.416}
\expandafter\def\csname cvhi@ext1.ext1|det_calibrated|audioseal_base_a0.5|payload16|f5tts|P2\endcsname{0.543}
\expandafter\def\csname cvn@ext1.ext1|det_calibrated|audioseal_base_a0.5|payload16|f5tts|P2\endcsname{143}
\expandafter\def\csname cvd@ext1.ext1|det_calibrated|audioseal_base_a0.5|payload16|f5tts|P2\endcsname{298}
\expandafter\def\csname cv@ext1.ext1|det_calibrated|audioseal_base_a0.5|payload16|f5tts|P2+A\endcsname{0}
\expandafter\def\csname cvlo@ext1.ext1|det_calibrated|audioseal_base_a0.5|payload16|f5tts|P2+A\endcsname{0}
\expandafter\def\csname cvhi@ext1.ext1|det_calibrated|audioseal_base_a0.5|payload16|f5tts|P2+A\endcsname{0}
\expandafter\def\csname cvn@ext1.ext1|det_calibrated|audioseal_base_a0.5|payload16|f5tts|P2+A\endcsname{0}
\expandafter\def\csname cvd@ext1.ext1|det_calibrated|audioseal_base_a0.5|payload16|f5tts|P2+A\endcsname{298}
\expandafter\def\csname cv@ext1.ext1|det_calibrated|audioseal_base_a0.5|payload16|f5tts|P3\endcsname{0.0034}
\expandafter\def\csname cvlo@ext1.ext1|det_calibrated|audioseal_base_a0.5|payload16|f5tts|P3\endcsname{0}
\expandafter\def\csname cvhi@ext1.ext1|det_calibrated|audioseal_base_a0.5|payload16|f5tts|P3\endcsname{0.0102}
\expandafter\def\csname cvn@ext1.ext1|det_calibrated|audioseal_base_a0.5|payload16|f5tts|P3\endcsname{1}
\expandafter\def\csname cvd@ext1.ext1|det_calibrated|audioseal_base_a0.5|payload16|f5tts|P3\endcsname{298}
\expandafter\def\csname cv@ext1.ext1|det_calibrated|audioseal_base_a0.5|payload16|f5tts|P3+A\endcsname{0}
\expandafter\def\csname cvlo@ext1.ext1|det_calibrated|audioseal_base_a0.5|payload16|f5tts|P3+A\endcsname{0}
\expandafter\def\csname cvhi@ext1.ext1|det_calibrated|audioseal_base_a0.5|payload16|f5tts|P3+A\endcsname{0}
\expandafter\def\csname cvn@ext1.ext1|det_calibrated|audioseal_base_a0.5|payload16|f5tts|P3+A\endcsname{0}
\expandafter\def\csname cvd@ext1.ext1|det_calibrated|audioseal_base_a0.5|payload16|f5tts|P3+A\endcsname{298}
\expandafter\def\csname cv@ext1.ext1|det_calibrated|audioseal_base_a0.5|payload16|f5tts|P4a\endcsname{0}
\expandafter\def\csname cvlo@ext1.ext1|det_calibrated|audioseal_base_a0.5|payload16|f5tts|P4a\endcsname{0}
\expandafter\def\csname cvhi@ext1.ext1|det_calibrated|audioseal_base_a0.5|payload16|f5tts|P4a\endcsname{0}
\expandafter\def\csname cvn@ext1.ext1|det_calibrated|audioseal_base_a0.5|payload16|f5tts|P4a\endcsname{0}
\expandafter\def\csname cvd@ext1.ext1|det_calibrated|audioseal_base_a0.5|payload16|f5tts|P4a\endcsname{298}
\expandafter\def\csname cv@ext1.ext1|det_calibrated|audioseal_base_a0.5|payload16|f5tts|P4a+A\endcsname{0}
\expandafter\def\csname cvlo@ext1.ext1|det_calibrated|audioseal_base_a0.5|payload16|f5tts|P4a+A\endcsname{0}
\expandafter\def\csname cvhi@ext1.ext1|det_calibrated|audioseal_base_a0.5|payload16|f5tts|P4a+A\endcsname{0}
\expandafter\def\csname cvn@ext1.ext1|det_calibrated|audioseal_base_a0.5|payload16|f5tts|P4a+A\endcsname{0}
\expandafter\def\csname cvd@ext1.ext1|det_calibrated|audioseal_base_a0.5|payload16|f5tts|P4a+A\endcsname{298}
\expandafter\def\csname cv@ext1.ext1|det_calibrated|audioseal_base_a0.5|presence|chatterbox|C0\endcsname{1}
\expandafter\def\csname cvlo@ext1.ext1|det_calibrated|audioseal_base_a0.5|presence|chatterbox|C0\endcsname{1}
\expandafter\def\csname cvhi@ext1.ext1|det_calibrated|audioseal_base_a0.5|presence|chatterbox|C0\endcsname{1}
\expandafter\def\csname cvn@ext1.ext1|det_calibrated|audioseal_base_a0.5|presence|chatterbox|C0\endcsname{300}
\expandafter\def\csname cvd@ext1.ext1|det_calibrated|audioseal_base_a0.5|presence|chatterbox|C0\endcsname{300}
\expandafter\def\csname cv@ext1.ext1|det_calibrated|audioseal_base_a0.5|presence|chatterbox|P1\endcsname{0.01}
\expandafter\def\csname cvlo@ext1.ext1|det_calibrated|audioseal_base_a0.5|presence|chatterbox|P1\endcsname{0}
\expandafter\def\csname cvhi@ext1.ext1|det_calibrated|audioseal_base_a0.5|presence|chatterbox|P1\endcsname{0.0231}
\expandafter\def\csname cvn@ext1.ext1|det_calibrated|audioseal_base_a0.5|presence|chatterbox|P1\endcsname{3}
\expandafter\def\csname cvd@ext1.ext1|det_calibrated|audioseal_base_a0.5|presence|chatterbox|P1\endcsname{300}
\expandafter\def\csname cv@ext1.ext1|det_calibrated|audioseal_base_a0.5|presence|chatterbox|P1+A\endcsname{0.0067}
\expandafter\def\csname cvlo@ext1.ext1|det_calibrated|audioseal_base_a0.5|presence|chatterbox|P1+A\endcsname{0}
\expandafter\def\csname cvhi@ext1.ext1|det_calibrated|audioseal_base_a0.5|presence|chatterbox|P1+A\endcsname{0.0168}
\expandafter\def\csname cvn@ext1.ext1|det_calibrated|audioseal_base_a0.5|presence|chatterbox|P1+A\endcsname{2}
\expandafter\def\csname cvd@ext1.ext1|det_calibrated|audioseal_base_a0.5|presence|chatterbox|P1+A\endcsname{300}
\expandafter\def\csname cv@ext1.ext1|det_calibrated|audioseal_base_a0.5|presence|chatterbox|P2\endcsname{0.597}
\expandafter\def\csname cvlo@ext1.ext1|det_calibrated|audioseal_base_a0.5|presence|chatterbox|P2\endcsname{0.533}
\expandafter\def\csname cvhi@ext1.ext1|det_calibrated|audioseal_base_a0.5|presence|chatterbox|P2\endcsname{0.655}
\expandafter\def\csname cvn@ext1.ext1|det_calibrated|audioseal_base_a0.5|presence|chatterbox|P2\endcsname{179}
\expandafter\def\csname cvd@ext1.ext1|det_calibrated|audioseal_base_a0.5|presence|chatterbox|P2\endcsname{300}
\expandafter\def\csname cv@ext1.ext1|det_calibrated|audioseal_base_a0.5|presence|chatterbox|P2+A\endcsname{0.0033}
\expandafter\def\csname cvlo@ext1.ext1|det_calibrated|audioseal_base_a0.5|presence|chatterbox|P2+A\endcsname{0}
\expandafter\def\csname cvhi@ext1.ext1|det_calibrated|audioseal_base_a0.5|presence|chatterbox|P2+A\endcsname{0.0101}
\expandafter\def\csname cvn@ext1.ext1|det_calibrated|audioseal_base_a0.5|presence|chatterbox|P2+A\endcsname{1}
\expandafter\def\csname cvd@ext1.ext1|det_calibrated|audioseal_base_a0.5|presence|chatterbox|P2+A\endcsname{300}
\expandafter\def\csname cv@ext1.ext1|det_calibrated|audioseal_base_a0.5|presence|chatterbox|P3\endcsname{0.0033}
\expandafter\def\csname cvlo@ext1.ext1|det_calibrated|audioseal_base_a0.5|presence|chatterbox|P3\endcsname{0}
\expandafter\def\csname cvhi@ext1.ext1|det_calibrated|audioseal_base_a0.5|presence|chatterbox|P3\endcsname{0.0101}
\expandafter\def\csname cvn@ext1.ext1|det_calibrated|audioseal_base_a0.5|presence|chatterbox|P3\endcsname{1}
\expandafter\def\csname cvd@ext1.ext1|det_calibrated|audioseal_base_a0.5|presence|chatterbox|P3\endcsname{300}
\expandafter\def\csname cv@ext1.ext1|det_calibrated|audioseal_base_a0.5|presence|chatterbox|P3+A\endcsname{0}
\expandafter\def\csname cvlo@ext1.ext1|det_calibrated|audioseal_base_a0.5|presence|chatterbox|P3+A\endcsname{0}
\expandafter\def\csname cvhi@ext1.ext1|det_calibrated|audioseal_base_a0.5|presence|chatterbox|P3+A\endcsname{0}
\expandafter\def\csname cvn@ext1.ext1|det_calibrated|audioseal_base_a0.5|presence|chatterbox|P3+A\endcsname{0}
\expandafter\def\csname cvd@ext1.ext1|det_calibrated|audioseal_base_a0.5|presence|chatterbox|P3+A\endcsname{300}
\expandafter\def\csname cv@ext1.ext1|det_calibrated|audioseal_base_a0.5|presence|chatterbox|P4a\endcsname{0}
\expandafter\def\csname cvlo@ext1.ext1|det_calibrated|audioseal_base_a0.5|presence|chatterbox|P4a\endcsname{0}
\expandafter\def\csname cvhi@ext1.ext1|det_calibrated|audioseal_base_a0.5|presence|chatterbox|P4a\endcsname{0}
\expandafter\def\csname cvn@ext1.ext1|det_calibrated|audioseal_base_a0.5|presence|chatterbox|P4a\endcsname{0}
\expandafter\def\csname cvd@ext1.ext1|det_calibrated|audioseal_base_a0.5|presence|chatterbox|P4a\endcsname{300}
\expandafter\def\csname cv@ext1.ext1|det_calibrated|audioseal_base_a0.5|presence|chatterbox|P4a+A\endcsname{0}
\expandafter\def\csname cvlo@ext1.ext1|det_calibrated|audioseal_base_a0.5|presence|chatterbox|P4a+A\endcsname{0}
\expandafter\def\csname cvhi@ext1.ext1|det_calibrated|audioseal_base_a0.5|presence|chatterbox|P4a+A\endcsname{0}
\expandafter\def\csname cvn@ext1.ext1|det_calibrated|audioseal_base_a0.5|presence|chatterbox|P4a+A\endcsname{0}
\expandafter\def\csname cvd@ext1.ext1|det_calibrated|audioseal_base_a0.5|presence|chatterbox|P4a+A\endcsname{300}
\expandafter\def\csname cv@ext1.ext1|det_calibrated|audioseal_base_a0.5|presence|cosyvoice2|C0\endcsname{1}
\expandafter\def\csname cvlo@ext1.ext1|det_calibrated|audioseal_base_a0.5|presence|cosyvoice2|C0\endcsname{1}
\expandafter\def\csname cvhi@ext1.ext1|det_calibrated|audioseal_base_a0.5|presence|cosyvoice2|C0\endcsname{1}
\expandafter\def\csname cvn@ext1.ext1|det_calibrated|audioseal_base_a0.5|presence|cosyvoice2|C0\endcsname{300}
\expandafter\def\csname cvd@ext1.ext1|det_calibrated|audioseal_base_a0.5|presence|cosyvoice2|C0\endcsname{300}
\expandafter\def\csname cv@ext1.ext1|det_calibrated|audioseal_base_a0.5|presence|cosyvoice2|P1\endcsname{0.0233}
\expandafter\def\csname cvlo@ext1.ext1|det_calibrated|audioseal_base_a0.5|presence|cosyvoice2|P1\endcsname{0.0099}
\expandafter\def\csname cvhi@ext1.ext1|det_calibrated|audioseal_base_a0.5|presence|cosyvoice2|P1\endcsname{0.0404}
\expandafter\def\csname cvn@ext1.ext1|det_calibrated|audioseal_base_a0.5|presence|cosyvoice2|P1\endcsname{7}
\expandafter\def\csname cvd@ext1.ext1|det_calibrated|audioseal_base_a0.5|presence|cosyvoice2|P1\endcsname{300}
\expandafter\def\csname cv@ext1.ext1|det_calibrated|audioseal_base_a0.5|presence|cosyvoice2|P1+A\endcsname{0.01}
\expandafter\def\csname cvlo@ext1.ext1|det_calibrated|audioseal_base_a0.5|presence|cosyvoice2|P1+A\endcsname{0}
\expandafter\def\csname cvhi@ext1.ext1|det_calibrated|audioseal_base_a0.5|presence|cosyvoice2|P1+A\endcsname{0.0232}
\expandafter\def\csname cvn@ext1.ext1|det_calibrated|audioseal_base_a0.5|presence|cosyvoice2|P1+A\endcsname{3}
\expandafter\def\csname cvd@ext1.ext1|det_calibrated|audioseal_base_a0.5|presence|cosyvoice2|P1+A\endcsname{300}
\expandafter\def\csname cv@ext1.ext1|det_calibrated|audioseal_base_a0.5|presence|cosyvoice2|P2\endcsname{0.667}
\expandafter\def\csname cvlo@ext1.ext1|det_calibrated|audioseal_base_a0.5|presence|cosyvoice2|P2\endcsname{0.617}
\expandafter\def\csname cvhi@ext1.ext1|det_calibrated|audioseal_base_a0.5|presence|cosyvoice2|P2\endcsname{0.712}
\expandafter\def\csname cvn@ext1.ext1|det_calibrated|audioseal_base_a0.5|presence|cosyvoice2|P2\endcsname{200}
\expandafter\def\csname cvd@ext1.ext1|det_calibrated|audioseal_base_a0.5|presence|cosyvoice2|P2\endcsname{300}
\expandafter\def\csname cv@ext1.ext1|det_calibrated|audioseal_base_a0.5|presence|cosyvoice2|P2+A\endcsname{0.0033}
\expandafter\def\csname cvlo@ext1.ext1|det_calibrated|audioseal_base_a0.5|presence|cosyvoice2|P2+A\endcsname{0}
\expandafter\def\csname cvhi@ext1.ext1|det_calibrated|audioseal_base_a0.5|presence|cosyvoice2|P2+A\endcsname{0.0101}
\expandafter\def\csname cvn@ext1.ext1|det_calibrated|audioseal_base_a0.5|presence|cosyvoice2|P2+A\endcsname{1}
\expandafter\def\csname cvd@ext1.ext1|det_calibrated|audioseal_base_a0.5|presence|cosyvoice2|P2+A\endcsname{300}
\expandafter\def\csname cv@ext1.ext1|det_calibrated|audioseal_base_a0.5|presence|cosyvoice2|P3\endcsname{0.0133}
\expandafter\def\csname cvlo@ext1.ext1|det_calibrated|audioseal_base_a0.5|presence|cosyvoice2|P3\endcsname{0.0033}
\expandafter\def\csname cvhi@ext1.ext1|det_calibrated|audioseal_base_a0.5|presence|cosyvoice2|P3\endcsname{0.0268}
\expandafter\def\csname cvn@ext1.ext1|det_calibrated|audioseal_base_a0.5|presence|cosyvoice2|P3\endcsname{4}
\expandafter\def\csname cvd@ext1.ext1|det_calibrated|audioseal_base_a0.5|presence|cosyvoice2|P3\endcsname{300}
\expandafter\def\csname cv@ext1.ext1|det_calibrated|audioseal_base_a0.5|presence|cosyvoice2|P3+A\endcsname{0.01}
\expandafter\def\csname cvlo@ext1.ext1|det_calibrated|audioseal_base_a0.5|presence|cosyvoice2|P3+A\endcsname{0}
\expandafter\def\csname cvhi@ext1.ext1|det_calibrated|audioseal_base_a0.5|presence|cosyvoice2|P3+A\endcsname{0.0233}
\expandafter\def\csname cvn@ext1.ext1|det_calibrated|audioseal_base_a0.5|presence|cosyvoice2|P3+A\endcsname{3}
\expandafter\def\csname cvd@ext1.ext1|det_calibrated|audioseal_base_a0.5|presence|cosyvoice2|P3+A\endcsname{300}
\expandafter\def\csname cv@ext1.ext1|det_calibrated|audioseal_base_a0.5|presence|cosyvoice2|P4a\endcsname{0.0133}
\expandafter\def\csname cvlo@ext1.ext1|det_calibrated|audioseal_base_a0.5|presence|cosyvoice2|P4a\endcsname{0.0033}
\expandafter\def\csname cvhi@ext1.ext1|det_calibrated|audioseal_base_a0.5|presence|cosyvoice2|P4a\endcsname{0.0268}
\expandafter\def\csname cvn@ext1.ext1|det_calibrated|audioseal_base_a0.5|presence|cosyvoice2|P4a\endcsname{4}
\expandafter\def\csname cvd@ext1.ext1|det_calibrated|audioseal_base_a0.5|presence|cosyvoice2|P4a\endcsname{300}
\expandafter\def\csname cv@ext1.ext1|det_calibrated|audioseal_base_a0.5|presence|cosyvoice2|P4a+A\endcsname{0.0067}
\expandafter\def\csname cvlo@ext1.ext1|det_calibrated|audioseal_base_a0.5|presence|cosyvoice2|P4a+A\endcsname{0}
\expandafter\def\csname cvhi@ext1.ext1|det_calibrated|audioseal_base_a0.5|presence|cosyvoice2|P4a+A\endcsname{0.0167}
\expandafter\def\csname cvn@ext1.ext1|det_calibrated|audioseal_base_a0.5|presence|cosyvoice2|P4a+A\endcsname{2}
\expandafter\def\csname cvd@ext1.ext1|det_calibrated|audioseal_base_a0.5|presence|cosyvoice2|P4a+A\endcsname{300}
\expandafter\def\csname cv@ext1.ext1|det_calibrated|audioseal_base_a0.5|presence|f5tts|C0\endcsname{1}
\expandafter\def\csname cvlo@ext1.ext1|det_calibrated|audioseal_base_a0.5|presence|f5tts|C0\endcsname{1}
\expandafter\def\csname cvhi@ext1.ext1|det_calibrated|audioseal_base_a0.5|presence|f5tts|C0\endcsname{1}
\expandafter\def\csname cvn@ext1.ext1|det_calibrated|audioseal_base_a0.5|presence|f5tts|C0\endcsname{298}
\expandafter\def\csname cvd@ext1.ext1|det_calibrated|audioseal_base_a0.5|presence|f5tts|C0\endcsname{298}
\expandafter\def\csname cv@ext1.ext1|det_calibrated|audioseal_base_a0.5|presence|f5tts|P1\endcsname{0.0235}
\expandafter\def\csname cvlo@ext1.ext1|det_calibrated|audioseal_base_a0.5|presence|f5tts|P1\endcsname{0.0096}
\expandafter\def\csname cvhi@ext1.ext1|det_calibrated|audioseal_base_a0.5|presence|f5tts|P1\endcsname{0.0407}
\expandafter\def\csname cvn@ext1.ext1|det_calibrated|audioseal_base_a0.5|presence|f5tts|P1\endcsname{7}
\expandafter\def\csname cvd@ext1.ext1|det_calibrated|audioseal_base_a0.5|presence|f5tts|P1\endcsname{298}
\expandafter\def\csname cv@ext1.ext1|det_calibrated|audioseal_base_a0.5|presence|f5tts|P1+A\endcsname{0}
\expandafter\def\csname cvlo@ext1.ext1|det_calibrated|audioseal_base_a0.5|presence|f5tts|P1+A\endcsname{0}
\expandafter\def\csname cvhi@ext1.ext1|det_calibrated|audioseal_base_a0.5|presence|f5tts|P1+A\endcsname{0}
\expandafter\def\csname cvn@ext1.ext1|det_calibrated|audioseal_base_a0.5|presence|f5tts|P1+A\endcsname{0}
\expandafter\def\csname cvd@ext1.ext1|det_calibrated|audioseal_base_a0.5|presence|f5tts|P1+A\endcsname{298}
\expandafter\def\csname cv@ext1.ext1|det_calibrated|audioseal_base_a0.5|presence|f5tts|P2\endcsname{0.497}
\expandafter\def\csname cvlo@ext1.ext1|det_calibrated|audioseal_base_a0.5|presence|f5tts|P2\endcsname{0.429}
\expandafter\def\csname cvhi@ext1.ext1|det_calibrated|audioseal_base_a0.5|presence|f5tts|P2\endcsname{0.564}
\expandafter\def\csname cvn@ext1.ext1|det_calibrated|audioseal_base_a0.5|presence|f5tts|P2\endcsname{148}
\expandafter\def\csname cvd@ext1.ext1|det_calibrated|audioseal_base_a0.5|presence|f5tts|P2\endcsname{298}
\expandafter\def\csname cv@ext1.ext1|det_calibrated|audioseal_base_a0.5|presence|f5tts|P2+A\endcsname{0}
\expandafter\def\csname cvlo@ext1.ext1|det_calibrated|audioseal_base_a0.5|presence|f5tts|P2+A\endcsname{0}
\expandafter\def\csname cvhi@ext1.ext1|det_calibrated|audioseal_base_a0.5|presence|f5tts|P2+A\endcsname{0}
\expandafter\def\csname cvn@ext1.ext1|det_calibrated|audioseal_base_a0.5|presence|f5tts|P2+A\endcsname{0}
\expandafter\def\csname cvd@ext1.ext1|det_calibrated|audioseal_base_a0.5|presence|f5tts|P2+A\endcsname{298}
\expandafter\def\csname cv@ext1.ext1|det_calibrated|audioseal_base_a0.5|presence|f5tts|P3\endcsname{0.0034}
\expandafter\def\csname cvlo@ext1.ext1|det_calibrated|audioseal_base_a0.5|presence|f5tts|P3\endcsname{0}
\expandafter\def\csname cvhi@ext1.ext1|det_calibrated|audioseal_base_a0.5|presence|f5tts|P3\endcsname{0.0102}
\expandafter\def\csname cvn@ext1.ext1|det_calibrated|audioseal_base_a0.5|presence|f5tts|P3\endcsname{1}
\expandafter\def\csname cvd@ext1.ext1|det_calibrated|audioseal_base_a0.5|presence|f5tts|P3\endcsname{298}
\expandafter\def\csname cv@ext1.ext1|det_calibrated|audioseal_base_a0.5|presence|f5tts|P3+A\endcsname{0}
\expandafter\def\csname cvlo@ext1.ext1|det_calibrated|audioseal_base_a0.5|presence|f5tts|P3+A\endcsname{0}
\expandafter\def\csname cvhi@ext1.ext1|det_calibrated|audioseal_base_a0.5|presence|f5tts|P3+A\endcsname{0}
\expandafter\def\csname cvn@ext1.ext1|det_calibrated|audioseal_base_a0.5|presence|f5tts|P3+A\endcsname{0}
\expandafter\def\csname cvd@ext1.ext1|det_calibrated|audioseal_base_a0.5|presence|f5tts|P3+A\endcsname{298}
\expandafter\def\csname cv@ext1.ext1|det_calibrated|audioseal_base_a0.5|presence|f5tts|P4a\endcsname{0}
\expandafter\def\csname cvlo@ext1.ext1|det_calibrated|audioseal_base_a0.5|presence|f5tts|P4a\endcsname{0}
\expandafter\def\csname cvhi@ext1.ext1|det_calibrated|audioseal_base_a0.5|presence|f5tts|P4a\endcsname{0}
\expandafter\def\csname cvn@ext1.ext1|det_calibrated|audioseal_base_a0.5|presence|f5tts|P4a\endcsname{0}
\expandafter\def\csname cvd@ext1.ext1|det_calibrated|audioseal_base_a0.5|presence|f5tts|P4a\endcsname{298}
\expandafter\def\csname cv@ext1.ext1|det_calibrated|audioseal_base_a0.5|presence|f5tts|P4a+A\endcsname{0}
\expandafter\def\csname cvlo@ext1.ext1|det_calibrated|audioseal_base_a0.5|presence|f5tts|P4a+A\endcsname{0}
\expandafter\def\csname cvhi@ext1.ext1|det_calibrated|audioseal_base_a0.5|presence|f5tts|P4a+A\endcsname{0}
\expandafter\def\csname cvn@ext1.ext1|det_calibrated|audioseal_base_a0.5|presence|f5tts|P4a+A\endcsname{0}
\expandafter\def\csname cvd@ext1.ext1|det_calibrated|audioseal_base_a0.5|presence|f5tts|P4a+A\endcsname{298}
\expandafter\def\csname cv@ext1.ext1|det_calibrated|audioseal_base|payload16|chatterbox|C0\endcsname{1}
\expandafter\def\csname cvlo@ext1.ext1|det_calibrated|audioseal_base|payload16|chatterbox|C0\endcsname{1}
\expandafter\def\csname cvhi@ext1.ext1|det_calibrated|audioseal_base|payload16|chatterbox|C0\endcsname{1}
\expandafter\def\csname cvn@ext1.ext1|det_calibrated|audioseal_base|payload16|chatterbox|C0\endcsname{300}
\expandafter\def\csname cvd@ext1.ext1|det_calibrated|audioseal_base|payload16|chatterbox|C0\endcsname{300}
\expandafter\def\csname cv@ext1.ext1|det_calibrated|audioseal_base|payload16|chatterbox|P1\endcsname{0}
\expandafter\def\csname cvlo@ext1.ext1|det_calibrated|audioseal_base|payload16|chatterbox|P1\endcsname{0}
\expandafter\def\csname cvhi@ext1.ext1|det_calibrated|audioseal_base|payload16|chatterbox|P1\endcsname{0}
\expandafter\def\csname cvn@ext1.ext1|det_calibrated|audioseal_base|payload16|chatterbox|P1\endcsname{0}
\expandafter\def\csname cvd@ext1.ext1|det_calibrated|audioseal_base|payload16|chatterbox|P1\endcsname{300}
\expandafter\def\csname cv@ext1.ext1|det_calibrated|audioseal_base|payload16|chatterbox|P1+A\endcsname{0}
\expandafter\def\csname cvlo@ext1.ext1|det_calibrated|audioseal_base|payload16|chatterbox|P1+A\endcsname{0}
\expandafter\def\csname cvhi@ext1.ext1|det_calibrated|audioseal_base|payload16|chatterbox|P1+A\endcsname{0}
\expandafter\def\csname cvn@ext1.ext1|det_calibrated|audioseal_base|payload16|chatterbox|P1+A\endcsname{0}
\expandafter\def\csname cvd@ext1.ext1|det_calibrated|audioseal_base|payload16|chatterbox|P1+A\endcsname{300}
\expandafter\def\csname cv@ext1.ext1|det_calibrated|audioseal_base|payload16|chatterbox|P2\endcsname{1}
\expandafter\def\csname cvlo@ext1.ext1|det_calibrated|audioseal_base|payload16|chatterbox|P2\endcsname{1}
\expandafter\def\csname cvhi@ext1.ext1|det_calibrated|audioseal_base|payload16|chatterbox|P2\endcsname{1}
\expandafter\def\csname cvn@ext1.ext1|det_calibrated|audioseal_base|payload16|chatterbox|P2\endcsname{300}
\expandafter\def\csname cvd@ext1.ext1|det_calibrated|audioseal_base|payload16|chatterbox|P2\endcsname{300}
\expandafter\def\csname cv@ext1.ext1|det_calibrated|audioseal_base|payload16|chatterbox|P2+A\endcsname{0}
\expandafter\def\csname cvlo@ext1.ext1|det_calibrated|audioseal_base|payload16|chatterbox|P2+A\endcsname{0}
\expandafter\def\csname cvhi@ext1.ext1|det_calibrated|audioseal_base|payload16|chatterbox|P2+A\endcsname{0}
\expandafter\def\csname cvn@ext1.ext1|det_calibrated|audioseal_base|payload16|chatterbox|P2+A\endcsname{0}
\expandafter\def\csname cvd@ext1.ext1|det_calibrated|audioseal_base|payload16|chatterbox|P2+A\endcsname{300}
\expandafter\def\csname cv@ext1.ext1|det_calibrated|audioseal_base|payload16|chatterbox|P3\endcsname{0}
\expandafter\def\csname cvlo@ext1.ext1|det_calibrated|audioseal_base|payload16|chatterbox|P3\endcsname{0}
\expandafter\def\csname cvhi@ext1.ext1|det_calibrated|audioseal_base|payload16|chatterbox|P3\endcsname{0}
\expandafter\def\csname cvn@ext1.ext1|det_calibrated|audioseal_base|payload16|chatterbox|P3\endcsname{0}
\expandafter\def\csname cvd@ext1.ext1|det_calibrated|audioseal_base|payload16|chatterbox|P3\endcsname{300}
\expandafter\def\csname cv@ext1.ext1|det_calibrated|audioseal_base|payload16|chatterbox|P3+A\endcsname{0}
\expandafter\def\csname cvlo@ext1.ext1|det_calibrated|audioseal_base|payload16|chatterbox|P3+A\endcsname{0}
\expandafter\def\csname cvhi@ext1.ext1|det_calibrated|audioseal_base|payload16|chatterbox|P3+A\endcsname{0}
\expandafter\def\csname cvn@ext1.ext1|det_calibrated|audioseal_base|payload16|chatterbox|P3+A\endcsname{0}
\expandafter\def\csname cvd@ext1.ext1|det_calibrated|audioseal_base|payload16|chatterbox|P3+A\endcsname{300}
\expandafter\def\csname cv@ext1.ext1|det_calibrated|audioseal_base|payload16|chatterbox|P4a\endcsname{0}
\expandafter\def\csname cvlo@ext1.ext1|det_calibrated|audioseal_base|payload16|chatterbox|P4a\endcsname{0}
\expandafter\def\csname cvhi@ext1.ext1|det_calibrated|audioseal_base|payload16|chatterbox|P4a\endcsname{0}
\expandafter\def\csname cvn@ext1.ext1|det_calibrated|audioseal_base|payload16|chatterbox|P4a\endcsname{0}
\expandafter\def\csname cvd@ext1.ext1|det_calibrated|audioseal_base|payload16|chatterbox|P4a\endcsname{300}
\expandafter\def\csname cv@ext1.ext1|det_calibrated|audioseal_base|payload16|chatterbox|P4a+A\endcsname{0}
\expandafter\def\csname cvlo@ext1.ext1|det_calibrated|audioseal_base|payload16|chatterbox|P4a+A\endcsname{0}
\expandafter\def\csname cvhi@ext1.ext1|det_calibrated|audioseal_base|payload16|chatterbox|P4a+A\endcsname{0}
\expandafter\def\csname cvn@ext1.ext1|det_calibrated|audioseal_base|payload16|chatterbox|P4a+A\endcsname{0}
\expandafter\def\csname cvd@ext1.ext1|det_calibrated|audioseal_base|payload16|chatterbox|P4a+A\endcsname{300}
\expandafter\def\csname cv@ext1.ext1|det_calibrated|audioseal_base|payload16|cosyvoice2|C0\endcsname{1}
\expandafter\def\csname cvlo@ext1.ext1|det_calibrated|audioseal_base|payload16|cosyvoice2|C0\endcsname{1}
\expandafter\def\csname cvhi@ext1.ext1|det_calibrated|audioseal_base|payload16|cosyvoice2|C0\endcsname{1}
\expandafter\def\csname cvn@ext1.ext1|det_calibrated|audioseal_base|payload16|cosyvoice2|C0\endcsname{300}
\expandafter\def\csname cvd@ext1.ext1|det_calibrated|audioseal_base|payload16|cosyvoice2|C0\endcsname{300}
\expandafter\def\csname cv@ext1.ext1|det_calibrated|audioseal_base|payload16|cosyvoice2|P1\endcsname{0.0067}
\expandafter\def\csname cvlo@ext1.ext1|det_calibrated|audioseal_base|payload16|cosyvoice2|P1\endcsname{0}
\expandafter\def\csname cvhi@ext1.ext1|det_calibrated|audioseal_base|payload16|cosyvoice2|P1\endcsname{0.0168}
\expandafter\def\csname cvn@ext1.ext1|det_calibrated|audioseal_base|payload16|cosyvoice2|P1\endcsname{2}
\expandafter\def\csname cvd@ext1.ext1|det_calibrated|audioseal_base|payload16|cosyvoice2|P1\endcsname{300}
\expandafter\def\csname cv@ext1.ext1|det_calibrated|audioseal_base|payload16|cosyvoice2|P1+A\endcsname{0}
\expandafter\def\csname cvlo@ext1.ext1|det_calibrated|audioseal_base|payload16|cosyvoice2|P1+A\endcsname{0}
\expandafter\def\csname cvhi@ext1.ext1|det_calibrated|audioseal_base|payload16|cosyvoice2|P1+A\endcsname{0}
\expandafter\def\csname cvn@ext1.ext1|det_calibrated|audioseal_base|payload16|cosyvoice2|P1+A\endcsname{0}
\expandafter\def\csname cvd@ext1.ext1|det_calibrated|audioseal_base|payload16|cosyvoice2|P1+A\endcsname{300}
\expandafter\def\csname cv@ext1.ext1|det_calibrated|audioseal_base|payload16|cosyvoice2|P2\endcsname{0.987}
\expandafter\def\csname cvlo@ext1.ext1|det_calibrated|audioseal_base|payload16|cosyvoice2|P2\endcsname{0.973}
\expandafter\def\csname cvhi@ext1.ext1|det_calibrated|audioseal_base|payload16|cosyvoice2|P2\endcsname{0.997}
\expandafter\def\csname cvn@ext1.ext1|det_calibrated|audioseal_base|payload16|cosyvoice2|P2\endcsname{296}
\expandafter\def\csname cvd@ext1.ext1|det_calibrated|audioseal_base|payload16|cosyvoice2|P2\endcsname{300}
\expandafter\def\csname cv@ext1.ext1|det_calibrated|audioseal_base|payload16|cosyvoice2|P2+A\endcsname{0}
\expandafter\def\csname cvlo@ext1.ext1|det_calibrated|audioseal_base|payload16|cosyvoice2|P2+A\endcsname{0}
\expandafter\def\csname cvhi@ext1.ext1|det_calibrated|audioseal_base|payload16|cosyvoice2|P2+A\endcsname{0}
\expandafter\def\csname cvn@ext1.ext1|det_calibrated|audioseal_base|payload16|cosyvoice2|P2+A\endcsname{0}
\expandafter\def\csname cvd@ext1.ext1|det_calibrated|audioseal_base|payload16|cosyvoice2|P2+A\endcsname{300}
\expandafter\def\csname cv@ext1.ext1|det_calibrated|audioseal_base|payload16|cosyvoice2|P3\endcsname{0.0067}
\expandafter\def\csname cvlo@ext1.ext1|det_calibrated|audioseal_base|payload16|cosyvoice2|P3\endcsname{0}
\expandafter\def\csname cvhi@ext1.ext1|det_calibrated|audioseal_base|payload16|cosyvoice2|P3\endcsname{0.0168}
\expandafter\def\csname cvn@ext1.ext1|det_calibrated|audioseal_base|payload16|cosyvoice2|P3\endcsname{2}
\expandafter\def\csname cvd@ext1.ext1|det_calibrated|audioseal_base|payload16|cosyvoice2|P3\endcsname{300}
\expandafter\def\csname cv@ext1.ext1|det_calibrated|audioseal_base|payload16|cosyvoice2|P3+A\endcsname{0}
\expandafter\def\csname cvlo@ext1.ext1|det_calibrated|audioseal_base|payload16|cosyvoice2|P3+A\endcsname{0}
\expandafter\def\csname cvhi@ext1.ext1|det_calibrated|audioseal_base|payload16|cosyvoice2|P3+A\endcsname{0}
\expandafter\def\csname cvn@ext1.ext1|det_calibrated|audioseal_base|payload16|cosyvoice2|P3+A\endcsname{0}
\expandafter\def\csname cvd@ext1.ext1|det_calibrated|audioseal_base|payload16|cosyvoice2|P3+A\endcsname{300}
\expandafter\def\csname cv@ext1.ext1|det_calibrated|audioseal_base|payload16|cosyvoice2|P4a\endcsname{0}
\expandafter\def\csname cvlo@ext1.ext1|det_calibrated|audioseal_base|payload16|cosyvoice2|P4a\endcsname{0}
\expandafter\def\csname cvhi@ext1.ext1|det_calibrated|audioseal_base|payload16|cosyvoice2|P4a\endcsname{0}
\expandafter\def\csname cvn@ext1.ext1|det_calibrated|audioseal_base|payload16|cosyvoice2|P4a\endcsname{0}
\expandafter\def\csname cvd@ext1.ext1|det_calibrated|audioseal_base|payload16|cosyvoice2|P4a\endcsname{300}
\expandafter\def\csname cv@ext1.ext1|det_calibrated|audioseal_base|payload16|cosyvoice2|P4a+A\endcsname{0}
\expandafter\def\csname cvlo@ext1.ext1|det_calibrated|audioseal_base|payload16|cosyvoice2|P4a+A\endcsname{0}
\expandafter\def\csname cvhi@ext1.ext1|det_calibrated|audioseal_base|payload16|cosyvoice2|P4a+A\endcsname{0}
\expandafter\def\csname cvn@ext1.ext1|det_calibrated|audioseal_base|payload16|cosyvoice2|P4a+A\endcsname{0}
\expandafter\def\csname cvd@ext1.ext1|det_calibrated|audioseal_base|payload16|cosyvoice2|P4a+A\endcsname{300}
\expandafter\def\csname cv@ext1.ext1|det_calibrated|audioseal_base|payload16|f5tts|C0\endcsname{1}
\expandafter\def\csname cvlo@ext1.ext1|det_calibrated|audioseal_base|payload16|f5tts|C0\endcsname{1}
\expandafter\def\csname cvhi@ext1.ext1|det_calibrated|audioseal_base|payload16|f5tts|C0\endcsname{1}
\expandafter\def\csname cvn@ext1.ext1|det_calibrated|audioseal_base|payload16|f5tts|C0\endcsname{298}
\expandafter\def\csname cvd@ext1.ext1|det_calibrated|audioseal_base|payload16|f5tts|C0\endcsname{298}
\expandafter\def\csname cv@ext1.ext1|det_calibrated|audioseal_base|payload16|f5tts|P1\endcsname{0.0034}
\expandafter\def\csname cvlo@ext1.ext1|det_calibrated|audioseal_base|payload16|f5tts|P1\endcsname{0}
\expandafter\def\csname cvhi@ext1.ext1|det_calibrated|audioseal_base|payload16|f5tts|P1\endcsname{0.0102}
\expandafter\def\csname cvn@ext1.ext1|det_calibrated|audioseal_base|payload16|f5tts|P1\endcsname{1}
\expandafter\def\csname cvd@ext1.ext1|det_calibrated|audioseal_base|payload16|f5tts|P1\endcsname{298}
\expandafter\def\csname cv@ext1.ext1|det_calibrated|audioseal_base|payload16|f5tts|P1+A\endcsname{0}
\expandafter\def\csname cvlo@ext1.ext1|det_calibrated|audioseal_base|payload16|f5tts|P1+A\endcsname{0}
\expandafter\def\csname cvhi@ext1.ext1|det_calibrated|audioseal_base|payload16|f5tts|P1+A\endcsname{0}
\expandafter\def\csname cvn@ext1.ext1|det_calibrated|audioseal_base|payload16|f5tts|P1+A\endcsname{0}
\expandafter\def\csname cvd@ext1.ext1|det_calibrated|audioseal_base|payload16|f5tts|P1+A\endcsname{298}
\expandafter\def\csname cv@ext1.ext1|det_calibrated|audioseal_base|payload16|f5tts|P2\endcsname{0.987}
\expandafter\def\csname cvlo@ext1.ext1|det_calibrated|audioseal_base|payload16|f5tts|P2\endcsname{0.973}
\expandafter\def\csname cvhi@ext1.ext1|det_calibrated|audioseal_base|payload16|f5tts|P2\endcsname{0.997}
\expandafter\def\csname cvn@ext1.ext1|det_calibrated|audioseal_base|payload16|f5tts|P2\endcsname{294}
\expandafter\def\csname cvd@ext1.ext1|det_calibrated|audioseal_base|payload16|f5tts|P2\endcsname{298}
\expandafter\def\csname cv@ext1.ext1|det_calibrated|audioseal_base|payload16|f5tts|P2+A\endcsname{0}
\expandafter\def\csname cvlo@ext1.ext1|det_calibrated|audioseal_base|payload16|f5tts|P2+A\endcsname{0}
\expandafter\def\csname cvhi@ext1.ext1|det_calibrated|audioseal_base|payload16|f5tts|P2+A\endcsname{0}
\expandafter\def\csname cvn@ext1.ext1|det_calibrated|audioseal_base|payload16|f5tts|P2+A\endcsname{0}
\expandafter\def\csname cvd@ext1.ext1|det_calibrated|audioseal_base|payload16|f5tts|P2+A\endcsname{298}
\expandafter\def\csname cv@ext1.ext1|det_calibrated|audioseal_base|payload16|f5tts|P3\endcsname{0}
\expandafter\def\csname cvlo@ext1.ext1|det_calibrated|audioseal_base|payload16|f5tts|P3\endcsname{0}
\expandafter\def\csname cvhi@ext1.ext1|det_calibrated|audioseal_base|payload16|f5tts|P3\endcsname{0}
\expandafter\def\csname cvn@ext1.ext1|det_calibrated|audioseal_base|payload16|f5tts|P3\endcsname{0}
\expandafter\def\csname cvd@ext1.ext1|det_calibrated|audioseal_base|payload16|f5tts|P3\endcsname{298}
\expandafter\def\csname cv@ext1.ext1|det_calibrated|audioseal_base|payload16|f5tts|P3+A\endcsname{0}
\expandafter\def\csname cvlo@ext1.ext1|det_calibrated|audioseal_base|payload16|f5tts|P3+A\endcsname{0}
\expandafter\def\csname cvhi@ext1.ext1|det_calibrated|audioseal_base|payload16|f5tts|P3+A\endcsname{0}
\expandafter\def\csname cvn@ext1.ext1|det_calibrated|audioseal_base|payload16|f5tts|P3+A\endcsname{0}
\expandafter\def\csname cvd@ext1.ext1|det_calibrated|audioseal_base|payload16|f5tts|P3+A\endcsname{298}
\expandafter\def\csname cv@ext1.ext1|det_calibrated|audioseal_base|payload16|f5tts|P4a\endcsname{0}
\expandafter\def\csname cvlo@ext1.ext1|det_calibrated|audioseal_base|payload16|f5tts|P4a\endcsname{0}
\expandafter\def\csname cvhi@ext1.ext1|det_calibrated|audioseal_base|payload16|f5tts|P4a\endcsname{0}
\expandafter\def\csname cvn@ext1.ext1|det_calibrated|audioseal_base|payload16|f5tts|P4a\endcsname{0}
\expandafter\def\csname cvd@ext1.ext1|det_calibrated|audioseal_base|payload16|f5tts|P4a\endcsname{298}
\expandafter\def\csname cv@ext1.ext1|det_calibrated|audioseal_base|payload16|f5tts|P4a+A\endcsname{0}
\expandafter\def\csname cvlo@ext1.ext1|det_calibrated|audioseal_base|payload16|f5tts|P4a+A\endcsname{0}
\expandafter\def\csname cvhi@ext1.ext1|det_calibrated|audioseal_base|payload16|f5tts|P4a+A\endcsname{0}
\expandafter\def\csname cvn@ext1.ext1|det_calibrated|audioseal_base|payload16|f5tts|P4a+A\endcsname{0}
\expandafter\def\csname cvd@ext1.ext1|det_calibrated|audioseal_base|payload16|f5tts|P4a+A\endcsname{298}
\expandafter\def\csname cv@ext1.ext1|det_calibrated|audioseal_base|presence|chatterbox|C0\endcsname{1}
\expandafter\def\csname cvlo@ext1.ext1|det_calibrated|audioseal_base|presence|chatterbox|C0\endcsname{1}
\expandafter\def\csname cvhi@ext1.ext1|det_calibrated|audioseal_base|presence|chatterbox|C0\endcsname{1}
\expandafter\def\csname cvn@ext1.ext1|det_calibrated|audioseal_base|presence|chatterbox|C0\endcsname{300}
\expandafter\def\csname cvd@ext1.ext1|det_calibrated|audioseal_base|presence|chatterbox|C0\endcsname{300}
\expandafter\def\csname cv@ext1.ext1|det_calibrated|audioseal_base|presence|chatterbox|P1\endcsname{0.417}
\expandafter\def\csname cvlo@ext1.ext1|det_calibrated|audioseal_base|presence|chatterbox|P1\endcsname{0.353}
\expandafter\def\csname cvhi@ext1.ext1|det_calibrated|audioseal_base|presence|chatterbox|P1\endcsname{0.48}
\expandafter\def\csname cvn@ext1.ext1|det_calibrated|audioseal_base|presence|chatterbox|P1\endcsname{125}
\expandafter\def\csname cvd@ext1.ext1|det_calibrated|audioseal_base|presence|chatterbox|P1\endcsname{300}
\expandafter\def\csname cv@ext1.ext1|det_calibrated|audioseal_base|presence|chatterbox|P1+A\endcsname{0.0333}
\expandafter\def\csname cvlo@ext1.ext1|det_calibrated|audioseal_base|presence|chatterbox|P1+A\endcsname{0.0134}
\expandafter\def\csname cvhi@ext1.ext1|det_calibrated|audioseal_base|presence|chatterbox|P1+A\endcsname{0.0565}
\expandafter\def\csname cvn@ext1.ext1|det_calibrated|audioseal_base|presence|chatterbox|P1+A\endcsname{10}
\expandafter\def\csname cvd@ext1.ext1|det_calibrated|audioseal_base|presence|chatterbox|P1+A\endcsname{300}
\expandafter\def\csname cv@ext1.ext1|det_calibrated|audioseal_base|presence|chatterbox|P2\endcsname{0.993}
\expandafter\def\csname cvlo@ext1.ext1|det_calibrated|audioseal_base|presence|chatterbox|P2\endcsname{0.983}
\expandafter\def\csname cvhi@ext1.ext1|det_calibrated|audioseal_base|presence|chatterbox|P2\endcsname{1}
\expandafter\def\csname cvn@ext1.ext1|det_calibrated|audioseal_base|presence|chatterbox|P2\endcsname{298}
\expandafter\def\csname cvd@ext1.ext1|det_calibrated|audioseal_base|presence|chatterbox|P2\endcsname{300}
\expandafter\def\csname cv@ext1.ext1|det_calibrated|audioseal_base|presence|chatterbox|P2+A\endcsname{0.0133}
\expandafter\def\csname cvlo@ext1.ext1|det_calibrated|audioseal_base|presence|chatterbox|P2+A\endcsname{0.0033}
\expandafter\def\csname cvhi@ext1.ext1|det_calibrated|audioseal_base|presence|chatterbox|P2+A\endcsname{0.0268}
\expandafter\def\csname cvn@ext1.ext1|det_calibrated|audioseal_base|presence|chatterbox|P2+A\endcsname{4}
\expandafter\def\csname cvd@ext1.ext1|det_calibrated|audioseal_base|presence|chatterbox|P2+A\endcsname{300}
\expandafter\def\csname cv@ext1.ext1|det_calibrated|audioseal_base|presence|chatterbox|P3\endcsname{0.51}
\expandafter\def\csname cvlo@ext1.ext1|det_calibrated|audioseal_base|presence|chatterbox|P3\endcsname{0.446}
\expandafter\def\csname cvhi@ext1.ext1|det_calibrated|audioseal_base|presence|chatterbox|P3\endcsname{0.572}
\expandafter\def\csname cvn@ext1.ext1|det_calibrated|audioseal_base|presence|chatterbox|P3\endcsname{153}
\expandafter\def\csname cvd@ext1.ext1|det_calibrated|audioseal_base|presence|chatterbox|P3\endcsname{300}
\expandafter\def\csname cv@ext1.ext1|det_calibrated|audioseal_base|presence|chatterbox|P3+A\endcsname{0.03}
\expandafter\def\csname cvlo@ext1.ext1|det_calibrated|audioseal_base|presence|chatterbox|P3+A\endcsname{0.0102}
\expandafter\def\csname cvhi@ext1.ext1|det_calibrated|audioseal_base|presence|chatterbox|P3+A\endcsname{0.0528}
\expandafter\def\csname cvn@ext1.ext1|det_calibrated|audioseal_base|presence|chatterbox|P3+A\endcsname{9}
\expandafter\def\csname cvd@ext1.ext1|det_calibrated|audioseal_base|presence|chatterbox|P3+A\endcsname{300}
\expandafter\def\csname cv@ext1.ext1|det_calibrated|audioseal_base|presence|chatterbox|P4a\endcsname{0.0767}
\expandafter\def\csname cvlo@ext1.ext1|det_calibrated|audioseal_base|presence|chatterbox|P4a\endcsname{0.0471}
\expandafter\def\csname cvhi@ext1.ext1|det_calibrated|audioseal_base|presence|chatterbox|P4a\endcsname{0.11}
\expandafter\def\csname cvn@ext1.ext1|det_calibrated|audioseal_base|presence|chatterbox|P4a\endcsname{23}
\expandafter\def\csname cvd@ext1.ext1|det_calibrated|audioseal_base|presence|chatterbox|P4a\endcsname{300}
\expandafter\def\csname cv@ext1.ext1|det_calibrated|audioseal_base|presence|chatterbox|P4a+A\endcsname{0}
\expandafter\def\csname cvlo@ext1.ext1|det_calibrated|audioseal_base|presence|chatterbox|P4a+A\endcsname{0}
\expandafter\def\csname cvhi@ext1.ext1|det_calibrated|audioseal_base|presence|chatterbox|P4a+A\endcsname{0}
\expandafter\def\csname cvn@ext1.ext1|det_calibrated|audioseal_base|presence|chatterbox|P4a+A\endcsname{0}
\expandafter\def\csname cvd@ext1.ext1|det_calibrated|audioseal_base|presence|chatterbox|P4a+A\endcsname{300}
\expandafter\def\csname cv@ext1.ext1|det_calibrated|audioseal_base|presence|cosyvoice2|C0\endcsname{1}
\expandafter\def\csname cvlo@ext1.ext1|det_calibrated|audioseal_base|presence|cosyvoice2|C0\endcsname{1}
\expandafter\def\csname cvhi@ext1.ext1|det_calibrated|audioseal_base|presence|cosyvoice2|C0\endcsname{1}
\expandafter\def\csname cvn@ext1.ext1|det_calibrated|audioseal_base|presence|cosyvoice2|C0\endcsname{300}
\expandafter\def\csname cvd@ext1.ext1|det_calibrated|audioseal_base|presence|cosyvoice2|C0\endcsname{300}
\expandafter\def\csname cv@ext1.ext1|det_calibrated|audioseal_base|presence|cosyvoice2|P1\endcsname{0.55}
\expandafter\def\csname cvlo@ext1.ext1|det_calibrated|audioseal_base|presence|cosyvoice2|P1\endcsname{0.493}
\expandafter\def\csname cvhi@ext1.ext1|det_calibrated|audioseal_base|presence|cosyvoice2|P1\endcsname{0.603}
\expandafter\def\csname cvn@ext1.ext1|det_calibrated|audioseal_base|presence|cosyvoice2|P1\endcsname{165}
\expandafter\def\csname cvd@ext1.ext1|det_calibrated|audioseal_base|presence|cosyvoice2|P1\endcsname{300}
\expandafter\def\csname cv@ext1.ext1|det_calibrated|audioseal_base|presence|cosyvoice2|P1+A\endcsname{0.06}
\expandafter\def\csname cvlo@ext1.ext1|det_calibrated|audioseal_base|presence|cosyvoice2|P1+A\endcsname{0.0365}
\expandafter\def\csname cvhi@ext1.ext1|det_calibrated|audioseal_base|presence|cosyvoice2|P1+A\endcsname{0.0867}
\expandafter\def\csname cvn@ext1.ext1|det_calibrated|audioseal_base|presence|cosyvoice2|P1+A\endcsname{18}
\expandafter\def\csname cvd@ext1.ext1|det_calibrated|audioseal_base|presence|cosyvoice2|P1+A\endcsname{300}
\expandafter\def\csname cv@ext1.ext1|det_calibrated|audioseal_base|presence|cosyvoice2|P2\endcsname{1}
\expandafter\def\csname cvlo@ext1.ext1|det_calibrated|audioseal_base|presence|cosyvoice2|P2\endcsname{1}
\expandafter\def\csname cvhi@ext1.ext1|det_calibrated|audioseal_base|presence|cosyvoice2|P2\endcsname{1}
\expandafter\def\csname cvn@ext1.ext1|det_calibrated|audioseal_base|presence|cosyvoice2|P2\endcsname{300}
\expandafter\def\csname cvd@ext1.ext1|det_calibrated|audioseal_base|presence|cosyvoice2|P2\endcsname{300}
\expandafter\def\csname cv@ext1.ext1|det_calibrated|audioseal_base|presence|cosyvoice2|P2+A\endcsname{0.0567}
\expandafter\def\csname cvlo@ext1.ext1|det_calibrated|audioseal_base|presence|cosyvoice2|P2+A\endcsname{0.0297}
\expandafter\def\csname cvhi@ext1.ext1|det_calibrated|audioseal_base|presence|cosyvoice2|P2+A\endcsname{0.0864}
\expandafter\def\csname cvn@ext1.ext1|det_calibrated|audioseal_base|presence|cosyvoice2|P2+A\endcsname{17}
\expandafter\def\csname cvd@ext1.ext1|det_calibrated|audioseal_base|presence|cosyvoice2|P2+A\endcsname{300}
\expandafter\def\csname cv@ext1.ext1|det_calibrated|audioseal_base|presence|cosyvoice2|P3\endcsname{0.64}
\expandafter\def\csname cvlo@ext1.ext1|det_calibrated|audioseal_base|presence|cosyvoice2|P3\endcsname{0.585}
\expandafter\def\csname cvhi@ext1.ext1|det_calibrated|audioseal_base|presence|cosyvoice2|P3\endcsname{0.692}
\expandafter\def\csname cvn@ext1.ext1|det_calibrated|audioseal_base|presence|cosyvoice2|P3\endcsname{192}
\expandafter\def\csname cvd@ext1.ext1|det_calibrated|audioseal_base|presence|cosyvoice2|P3\endcsname{300}
\expandafter\def\csname cv@ext1.ext1|det_calibrated|audioseal_base|presence|cosyvoice2|P3+A\endcsname{0.0433}
\expandafter\def\csname cvlo@ext1.ext1|det_calibrated|audioseal_base|presence|cosyvoice2|P3+A\endcsname{0.0201}
\expandafter\def\csname cvhi@ext1.ext1|det_calibrated|audioseal_base|presence|cosyvoice2|P3+A\endcsname{0.0698}
\expandafter\def\csname cvn@ext1.ext1|det_calibrated|audioseal_base|presence|cosyvoice2|P3+A\endcsname{13}
\expandafter\def\csname cvd@ext1.ext1|det_calibrated|audioseal_base|presence|cosyvoice2|P3+A\endcsname{300}
\expandafter\def\csname cv@ext1.ext1|det_calibrated|audioseal_base|presence|cosyvoice2|P4a\endcsname{0.107}
\expandafter\def\csname cvlo@ext1.ext1|det_calibrated|audioseal_base|presence|cosyvoice2|P4a\endcsname{0.0769}
\expandafter\def\csname cvhi@ext1.ext1|det_calibrated|audioseal_base|presence|cosyvoice2|P4a\endcsname{0.137}
\expandafter\def\csname cvn@ext1.ext1|det_calibrated|audioseal_base|presence|cosyvoice2|P4a\endcsname{32}
\expandafter\def\csname cvd@ext1.ext1|det_calibrated|audioseal_base|presence|cosyvoice2|P4a\endcsname{300}
\expandafter\def\csname cv@ext1.ext1|det_calibrated|audioseal_base|presence|cosyvoice2|P4a+A\endcsname{0}
\expandafter\def\csname cvlo@ext1.ext1|det_calibrated|audioseal_base|presence|cosyvoice2|P4a+A\endcsname{0}
\expandafter\def\csname cvhi@ext1.ext1|det_calibrated|audioseal_base|presence|cosyvoice2|P4a+A\endcsname{0}
\expandafter\def\csname cvn@ext1.ext1|det_calibrated|audioseal_base|presence|cosyvoice2|P4a+A\endcsname{0}
\expandafter\def\csname cvd@ext1.ext1|det_calibrated|audioseal_base|presence|cosyvoice2|P4a+A\endcsname{300}
\expandafter\def\csname cv@ext1.ext1|det_calibrated|audioseal_base|presence|f5tts|C0\endcsname{1}
\expandafter\def\csname cvlo@ext1.ext1|det_calibrated|audioseal_base|presence|f5tts|C0\endcsname{1}
\expandafter\def\csname cvhi@ext1.ext1|det_calibrated|audioseal_base|presence|f5tts|C0\endcsname{1}
\expandafter\def\csname cvn@ext1.ext1|det_calibrated|audioseal_base|presence|f5tts|C0\endcsname{298}
\expandafter\def\csname cvd@ext1.ext1|det_calibrated|audioseal_base|presence|f5tts|C0\endcsname{298}
\expandafter\def\csname cv@ext1.ext1|det_calibrated|audioseal_base|presence|f5tts|P1\endcsname{0.466}
\expandafter\def\csname cvlo@ext1.ext1|det_calibrated|audioseal_base|presence|f5tts|P1\endcsname{0.407}
\expandafter\def\csname cvhi@ext1.ext1|det_calibrated|audioseal_base|presence|f5tts|P1\endcsname{0.523}
\expandafter\def\csname cvn@ext1.ext1|det_calibrated|audioseal_base|presence|f5tts|P1\endcsname{139}
\expandafter\def\csname cvd@ext1.ext1|det_calibrated|audioseal_base|presence|f5tts|P1\endcsname{298}
\expandafter\def\csname cv@ext1.ext1|det_calibrated|audioseal_base|presence|f5tts|P1+A\endcsname{0.0772}
\expandafter\def\csname cvlo@ext1.ext1|det_calibrated|audioseal_base|presence|f5tts|P1+A\endcsname{0.0497}
\expandafter\def\csname cvhi@ext1.ext1|det_calibrated|audioseal_base|presence|f5tts|P1+A\endcsname{0.108}
\expandafter\def\csname cvn@ext1.ext1|det_calibrated|audioseal_base|presence|f5tts|P1+A\endcsname{23}
\expandafter\def\csname cvd@ext1.ext1|det_calibrated|audioseal_base|presence|f5tts|P1+A\endcsname{298}
\expandafter\def\csname cv@ext1.ext1|det_calibrated|audioseal_base|presence|f5tts|P2\endcsname{1}
\expandafter\def\csname cvlo@ext1.ext1|det_calibrated|audioseal_base|presence|f5tts|P2\endcsname{1}
\expandafter\def\csname cvhi@ext1.ext1|det_calibrated|audioseal_base|presence|f5tts|P2\endcsname{1}
\expandafter\def\csname cvn@ext1.ext1|det_calibrated|audioseal_base|presence|f5tts|P2\endcsname{298}
\expandafter\def\csname cvd@ext1.ext1|det_calibrated|audioseal_base|presence|f5tts|P2\endcsname{298}
\expandafter\def\csname cv@ext1.ext1|det_calibrated|audioseal_base|presence|f5tts|P2+A\endcsname{0.0839}
\expandafter\def\csname cvlo@ext1.ext1|det_calibrated|audioseal_base|presence|f5tts|P2+A\endcsname{0.0548}
\expandafter\def\csname cvhi@ext1.ext1|det_calibrated|audioseal_base|presence|f5tts|P2+A\endcsname{0.114}
\expandafter\def\csname cvn@ext1.ext1|det_calibrated|audioseal_base|presence|f5tts|P2+A\endcsname{25}
\expandafter\def\csname cvd@ext1.ext1|det_calibrated|audioseal_base|presence|f5tts|P2+A\endcsname{298}
\expandafter\def\csname cv@ext1.ext1|det_calibrated|audioseal_base|presence|f5tts|P3\endcsname{0.463}
\expandafter\def\csname cvlo@ext1.ext1|det_calibrated|audioseal_base|presence|f5tts|P3\endcsname{0.408}
\expandafter\def\csname cvhi@ext1.ext1|det_calibrated|audioseal_base|presence|f5tts|P3\endcsname{0.524}
\expandafter\def\csname cvn@ext1.ext1|det_calibrated|audioseal_base|presence|f5tts|P3\endcsname{138}
\expandafter\def\csname cvd@ext1.ext1|det_calibrated|audioseal_base|presence|f5tts|P3\endcsname{298}
\expandafter\def\csname cv@ext1.ext1|det_calibrated|audioseal_base|presence|f5tts|P3+A\endcsname{0.0235}
\expandafter\def\csname cvlo@ext1.ext1|det_calibrated|audioseal_base|presence|f5tts|P3+A\endcsname{0.0098}
\expandafter\def\csname cvhi@ext1.ext1|det_calibrated|audioseal_base|presence|f5tts|P3+A\endcsname{0.0433}
\expandafter\def\csname cvn@ext1.ext1|det_calibrated|audioseal_base|presence|f5tts|P3+A\endcsname{7}
\expandafter\def\csname cvd@ext1.ext1|det_calibrated|audioseal_base|presence|f5tts|P3+A\endcsname{298}
\expandafter\def\csname cv@ext1.ext1|det_calibrated|audioseal_base|presence|f5tts|P4a\endcsname{0.0604}
\expandafter\def\csname cvlo@ext1.ext1|det_calibrated|audioseal_base|presence|f5tts|P4a\endcsname{0.0368}
\expandafter\def\csname cvhi@ext1.ext1|det_calibrated|audioseal_base|presence|f5tts|P4a\endcsname{0.0864}
\expandafter\def\csname cvn@ext1.ext1|det_calibrated|audioseal_base|presence|f5tts|P4a\endcsname{18}
\expandafter\def\csname cvd@ext1.ext1|det_calibrated|audioseal_base|presence|f5tts|P4a\endcsname{298}
\expandafter\def\csname cv@ext1.ext1|det_calibrated|audioseal_base|presence|f5tts|P4a+A\endcsname{0}
\expandafter\def\csname cvlo@ext1.ext1|det_calibrated|audioseal_base|presence|f5tts|P4a+A\endcsname{0}
\expandafter\def\csname cvhi@ext1.ext1|det_calibrated|audioseal_base|presence|f5tts|P4a+A\endcsname{0}
\expandafter\def\csname cvn@ext1.ext1|det_calibrated|audioseal_base|presence|f5tts|P4a+A\endcsname{0}
\expandafter\def\csname cvd@ext1.ext1|det_calibrated|audioseal_base|presence|f5tts|P4a+A\endcsname{298}
\expandafter\def\csname cv@ext1.ext1|det_calibrated|audioseal_streaming_a0.5|payload16|chatterbox|C0\endcsname{1}
\expandafter\def\csname cvlo@ext1.ext1|det_calibrated|audioseal_streaming_a0.5|payload16|chatterbox|C0\endcsname{1}
\expandafter\def\csname cvhi@ext1.ext1|det_calibrated|audioseal_streaming_a0.5|payload16|chatterbox|C0\endcsname{1}
\expandafter\def\csname cvn@ext1.ext1|det_calibrated|audioseal_streaming_a0.5|payload16|chatterbox|C0\endcsname{300}
\expandafter\def\csname cvd@ext1.ext1|det_calibrated|audioseal_streaming_a0.5|payload16|chatterbox|C0\endcsname{300}
\expandafter\def\csname cv@ext1.ext1|det_calibrated|audioseal_streaming_a0.5|payload16|chatterbox|P1\endcsname{0}
\expandafter\def\csname cvlo@ext1.ext1|det_calibrated|audioseal_streaming_a0.5|payload16|chatterbox|P1\endcsname{0}
\expandafter\def\csname cvhi@ext1.ext1|det_calibrated|audioseal_streaming_a0.5|payload16|chatterbox|P1\endcsname{0}
\expandafter\def\csname cvn@ext1.ext1|det_calibrated|audioseal_streaming_a0.5|payload16|chatterbox|P1\endcsname{0}
\expandafter\def\csname cvd@ext1.ext1|det_calibrated|audioseal_streaming_a0.5|payload16|chatterbox|P1\endcsname{300}
\expandafter\def\csname cv@ext1.ext1|det_calibrated|audioseal_streaming_a0.5|payload16|chatterbox|P1+A\endcsname{0}
\expandafter\def\csname cvlo@ext1.ext1|det_calibrated|audioseal_streaming_a0.5|payload16|chatterbox|P1+A\endcsname{0}
\expandafter\def\csname cvhi@ext1.ext1|det_calibrated|audioseal_streaming_a0.5|payload16|chatterbox|P1+A\endcsname{0}
\expandafter\def\csname cvn@ext1.ext1|det_calibrated|audioseal_streaming_a0.5|payload16|chatterbox|P1+A\endcsname{0}
\expandafter\def\csname cvd@ext1.ext1|det_calibrated|audioseal_streaming_a0.5|payload16|chatterbox|P1+A\endcsname{300}
\expandafter\def\csname cv@ext1.ext1|det_calibrated|audioseal_streaming_a0.5|payload16|chatterbox|P2\endcsname{0.357}
\expandafter\def\csname cvlo@ext1.ext1|det_calibrated|audioseal_streaming_a0.5|payload16|chatterbox|P2\endcsname{0.302}
\expandafter\def\csname cvhi@ext1.ext1|det_calibrated|audioseal_streaming_a0.5|payload16|chatterbox|P2\endcsname{0.411}
\expandafter\def\csname cvn@ext1.ext1|det_calibrated|audioseal_streaming_a0.5|payload16|chatterbox|P2\endcsname{107}
\expandafter\def\csname cvd@ext1.ext1|det_calibrated|audioseal_streaming_a0.5|payload16|chatterbox|P2\endcsname{300}
\expandafter\def\csname cv@ext1.ext1|det_calibrated|audioseal_streaming_a0.5|payload16|chatterbox|P2+A\endcsname{0}
\expandafter\def\csname cvlo@ext1.ext1|det_calibrated|audioseal_streaming_a0.5|payload16|chatterbox|P2+A\endcsname{0}
\expandafter\def\csname cvhi@ext1.ext1|det_calibrated|audioseal_streaming_a0.5|payload16|chatterbox|P2+A\endcsname{0}
\expandafter\def\csname cvn@ext1.ext1|det_calibrated|audioseal_streaming_a0.5|payload16|chatterbox|P2+A\endcsname{0}
\expandafter\def\csname cvd@ext1.ext1|det_calibrated|audioseal_streaming_a0.5|payload16|chatterbox|P2+A\endcsname{300}
\expandafter\def\csname cv@ext1.ext1|det_calibrated|audioseal_streaming_a0.5|payload16|chatterbox|P3\endcsname{0}
\expandafter\def\csname cvlo@ext1.ext1|det_calibrated|audioseal_streaming_a0.5|payload16|chatterbox|P3\endcsname{0}
\expandafter\def\csname cvhi@ext1.ext1|det_calibrated|audioseal_streaming_a0.5|payload16|chatterbox|P3\endcsname{0}
\expandafter\def\csname cvn@ext1.ext1|det_calibrated|audioseal_streaming_a0.5|payload16|chatterbox|P3\endcsname{0}
\expandafter\def\csname cvd@ext1.ext1|det_calibrated|audioseal_streaming_a0.5|payload16|chatterbox|P3\endcsname{300}
\expandafter\def\csname cv@ext1.ext1|det_calibrated|audioseal_streaming_a0.5|payload16|chatterbox|P3+A\endcsname{0}
\expandafter\def\csname cvlo@ext1.ext1|det_calibrated|audioseal_streaming_a0.5|payload16|chatterbox|P3+A\endcsname{0}
\expandafter\def\csname cvhi@ext1.ext1|det_calibrated|audioseal_streaming_a0.5|payload16|chatterbox|P3+A\endcsname{0}
\expandafter\def\csname cvn@ext1.ext1|det_calibrated|audioseal_streaming_a0.5|payload16|chatterbox|P3+A\endcsname{0}
\expandafter\def\csname cvd@ext1.ext1|det_calibrated|audioseal_streaming_a0.5|payload16|chatterbox|P3+A\endcsname{300}
\expandafter\def\csname cv@ext1.ext1|det_calibrated|audioseal_streaming_a0.5|payload16|chatterbox|P4a\endcsname{0}
\expandafter\def\csname cvlo@ext1.ext1|det_calibrated|audioseal_streaming_a0.5|payload16|chatterbox|P4a\endcsname{0}
\expandafter\def\csname cvhi@ext1.ext1|det_calibrated|audioseal_streaming_a0.5|payload16|chatterbox|P4a\endcsname{0}
\expandafter\def\csname cvn@ext1.ext1|det_calibrated|audioseal_streaming_a0.5|payload16|chatterbox|P4a\endcsname{0}
\expandafter\def\csname cvd@ext1.ext1|det_calibrated|audioseal_streaming_a0.5|payload16|chatterbox|P4a\endcsname{300}
\expandafter\def\csname cv@ext1.ext1|det_calibrated|audioseal_streaming_a0.5|payload16|chatterbox|P4a+A\endcsname{0}
\expandafter\def\csname cvlo@ext1.ext1|det_calibrated|audioseal_streaming_a0.5|payload16|chatterbox|P4a+A\endcsname{0}
\expandafter\def\csname cvhi@ext1.ext1|det_calibrated|audioseal_streaming_a0.5|payload16|chatterbox|P4a+A\endcsname{0}
\expandafter\def\csname cvn@ext1.ext1|det_calibrated|audioseal_streaming_a0.5|payload16|chatterbox|P4a+A\endcsname{0}
\expandafter\def\csname cvd@ext1.ext1|det_calibrated|audioseal_streaming_a0.5|payload16|chatterbox|P4a+A\endcsname{300}
\expandafter\def\csname cv@ext1.ext1|det_calibrated|audioseal_streaming_a0.5|payload16|cosyvoice2|C0\endcsname{1}
\expandafter\def\csname cvlo@ext1.ext1|det_calibrated|audioseal_streaming_a0.5|payload16|cosyvoice2|C0\endcsname{1}
\expandafter\def\csname cvhi@ext1.ext1|det_calibrated|audioseal_streaming_a0.5|payload16|cosyvoice2|C0\endcsname{1}
\expandafter\def\csname cvn@ext1.ext1|det_calibrated|audioseal_streaming_a0.5|payload16|cosyvoice2|C0\endcsname{300}
\expandafter\def\csname cvd@ext1.ext1|det_calibrated|audioseal_streaming_a0.5|payload16|cosyvoice2|C0\endcsname{300}
\expandafter\def\csname cv@ext1.ext1|det_calibrated|audioseal_streaming_a0.5|payload16|cosyvoice2|P1\endcsname{0}
\expandafter\def\csname cvlo@ext1.ext1|det_calibrated|audioseal_streaming_a0.5|payload16|cosyvoice2|P1\endcsname{0}
\expandafter\def\csname cvhi@ext1.ext1|det_calibrated|audioseal_streaming_a0.5|payload16|cosyvoice2|P1\endcsname{0}
\expandafter\def\csname cvn@ext1.ext1|det_calibrated|audioseal_streaming_a0.5|payload16|cosyvoice2|P1\endcsname{0}
\expandafter\def\csname cvd@ext1.ext1|det_calibrated|audioseal_streaming_a0.5|payload16|cosyvoice2|P1\endcsname{300}
\expandafter\def\csname cv@ext1.ext1|det_calibrated|audioseal_streaming_a0.5|payload16|cosyvoice2|P1+A\endcsname{0}
\expandafter\def\csname cvlo@ext1.ext1|det_calibrated|audioseal_streaming_a0.5|payload16|cosyvoice2|P1+A\endcsname{0}
\expandafter\def\csname cvhi@ext1.ext1|det_calibrated|audioseal_streaming_a0.5|payload16|cosyvoice2|P1+A\endcsname{0}
\expandafter\def\csname cvn@ext1.ext1|det_calibrated|audioseal_streaming_a0.5|payload16|cosyvoice2|P1+A\endcsname{0}
\expandafter\def\csname cvd@ext1.ext1|det_calibrated|audioseal_streaming_a0.5|payload16|cosyvoice2|P1+A\endcsname{300}
\expandafter\def\csname cv@ext1.ext1|det_calibrated|audioseal_streaming_a0.5|payload16|cosyvoice2|P2\endcsname{0.427}
\expandafter\def\csname cvlo@ext1.ext1|det_calibrated|audioseal_streaming_a0.5|payload16|cosyvoice2|P2\endcsname{0.369}
\expandafter\def\csname cvhi@ext1.ext1|det_calibrated|audioseal_streaming_a0.5|payload16|cosyvoice2|P2\endcsname{0.482}
\expandafter\def\csname cvn@ext1.ext1|det_calibrated|audioseal_streaming_a0.5|payload16|cosyvoice2|P2\endcsname{128}
\expandafter\def\csname cvd@ext1.ext1|det_calibrated|audioseal_streaming_a0.5|payload16|cosyvoice2|P2\endcsname{300}
\expandafter\def\csname cv@ext1.ext1|det_calibrated|audioseal_streaming_a0.5|payload16|cosyvoice2|P2+A\endcsname{0}
\expandafter\def\csname cvlo@ext1.ext1|det_calibrated|audioseal_streaming_a0.5|payload16|cosyvoice2|P2+A\endcsname{0}
\expandafter\def\csname cvhi@ext1.ext1|det_calibrated|audioseal_streaming_a0.5|payload16|cosyvoice2|P2+A\endcsname{0}
\expandafter\def\csname cvn@ext1.ext1|det_calibrated|audioseal_streaming_a0.5|payload16|cosyvoice2|P2+A\endcsname{0}
\expandafter\def\csname cvd@ext1.ext1|det_calibrated|audioseal_streaming_a0.5|payload16|cosyvoice2|P2+A\endcsname{300}
\expandafter\def\csname cv@ext1.ext1|det_calibrated|audioseal_streaming_a0.5|payload16|cosyvoice2|P3\endcsname{0}
\expandafter\def\csname cvlo@ext1.ext1|det_calibrated|audioseal_streaming_a0.5|payload16|cosyvoice2|P3\endcsname{0}
\expandafter\def\csname cvhi@ext1.ext1|det_calibrated|audioseal_streaming_a0.5|payload16|cosyvoice2|P3\endcsname{0}
\expandafter\def\csname cvn@ext1.ext1|det_calibrated|audioseal_streaming_a0.5|payload16|cosyvoice2|P3\endcsname{0}
\expandafter\def\csname cvd@ext1.ext1|det_calibrated|audioseal_streaming_a0.5|payload16|cosyvoice2|P3\endcsname{300}
\expandafter\def\csname cv@ext1.ext1|det_calibrated|audioseal_streaming_a0.5|payload16|cosyvoice2|P3+A\endcsname{0}
\expandafter\def\csname cvlo@ext1.ext1|det_calibrated|audioseal_streaming_a0.5|payload16|cosyvoice2|P3+A\endcsname{0}
\expandafter\def\csname cvhi@ext1.ext1|det_calibrated|audioseal_streaming_a0.5|payload16|cosyvoice2|P3+A\endcsname{0}
\expandafter\def\csname cvn@ext1.ext1|det_calibrated|audioseal_streaming_a0.5|payload16|cosyvoice2|P3+A\endcsname{0}
\expandafter\def\csname cvd@ext1.ext1|det_calibrated|audioseal_streaming_a0.5|payload16|cosyvoice2|P3+A\endcsname{300}
\expandafter\def\csname cv@ext1.ext1|det_calibrated|audioseal_streaming_a0.5|payload16|cosyvoice2|P4a\endcsname{0}
\expandafter\def\csname cvlo@ext1.ext1|det_calibrated|audioseal_streaming_a0.5|payload16|cosyvoice2|P4a\endcsname{0}
\expandafter\def\csname cvhi@ext1.ext1|det_calibrated|audioseal_streaming_a0.5|payload16|cosyvoice2|P4a\endcsname{0}
\expandafter\def\csname cvn@ext1.ext1|det_calibrated|audioseal_streaming_a0.5|payload16|cosyvoice2|P4a\endcsname{0}
\expandafter\def\csname cvd@ext1.ext1|det_calibrated|audioseal_streaming_a0.5|payload16|cosyvoice2|P4a\endcsname{300}
\expandafter\def\csname cv@ext1.ext1|det_calibrated|audioseal_streaming_a0.5|payload16|cosyvoice2|P4a+A\endcsname{0}
\expandafter\def\csname cvlo@ext1.ext1|det_calibrated|audioseal_streaming_a0.5|payload16|cosyvoice2|P4a+A\endcsname{0}
\expandafter\def\csname cvhi@ext1.ext1|det_calibrated|audioseal_streaming_a0.5|payload16|cosyvoice2|P4a+A\endcsname{0}
\expandafter\def\csname cvn@ext1.ext1|det_calibrated|audioseal_streaming_a0.5|payload16|cosyvoice2|P4a+A\endcsname{0}
\expandafter\def\csname cvd@ext1.ext1|det_calibrated|audioseal_streaming_a0.5|payload16|cosyvoice2|P4a+A\endcsname{300}
\expandafter\def\csname cv@ext1.ext1|det_calibrated|audioseal_streaming_a0.5|payload16|f5tts|C0\endcsname{1}
\expandafter\def\csname cvlo@ext1.ext1|det_calibrated|audioseal_streaming_a0.5|payload16|f5tts|C0\endcsname{1}
\expandafter\def\csname cvhi@ext1.ext1|det_calibrated|audioseal_streaming_a0.5|payload16|f5tts|C0\endcsname{1}
\expandafter\def\csname cvn@ext1.ext1|det_calibrated|audioseal_streaming_a0.5|payload16|f5tts|C0\endcsname{298}
\expandafter\def\csname cvd@ext1.ext1|det_calibrated|audioseal_streaming_a0.5|payload16|f5tts|C0\endcsname{298}
\expandafter\def\csname cv@ext1.ext1|det_calibrated|audioseal_streaming_a0.5|payload16|f5tts|P1\endcsname{0}
\expandafter\def\csname cvlo@ext1.ext1|det_calibrated|audioseal_streaming_a0.5|payload16|f5tts|P1\endcsname{0}
\expandafter\def\csname cvhi@ext1.ext1|det_calibrated|audioseal_streaming_a0.5|payload16|f5tts|P1\endcsname{0}
\expandafter\def\csname cvn@ext1.ext1|det_calibrated|audioseal_streaming_a0.5|payload16|f5tts|P1\endcsname{0}
\expandafter\def\csname cvd@ext1.ext1|det_calibrated|audioseal_streaming_a0.5|payload16|f5tts|P1\endcsname{298}
\expandafter\def\csname cv@ext1.ext1|det_calibrated|audioseal_streaming_a0.5|payload16|f5tts|P1+A\endcsname{0}
\expandafter\def\csname cvlo@ext1.ext1|det_calibrated|audioseal_streaming_a0.5|payload16|f5tts|P1+A\endcsname{0}
\expandafter\def\csname cvhi@ext1.ext1|det_calibrated|audioseal_streaming_a0.5|payload16|f5tts|P1+A\endcsname{0}
\expandafter\def\csname cvn@ext1.ext1|det_calibrated|audioseal_streaming_a0.5|payload16|f5tts|P1+A\endcsname{0}
\expandafter\def\csname cvd@ext1.ext1|det_calibrated|audioseal_streaming_a0.5|payload16|f5tts|P1+A\endcsname{298}
\expandafter\def\csname cv@ext1.ext1|det_calibrated|audioseal_streaming_a0.5|payload16|f5tts|P2\endcsname{0.302}
\expandafter\def\csname cvlo@ext1.ext1|det_calibrated|audioseal_streaming_a0.5|payload16|f5tts|P2\endcsname{0.247}
\expandafter\def\csname cvhi@ext1.ext1|det_calibrated|audioseal_streaming_a0.5|payload16|f5tts|P2\endcsname{0.361}
\expandafter\def\csname cvn@ext1.ext1|det_calibrated|audioseal_streaming_a0.5|payload16|f5tts|P2\endcsname{90}
\expandafter\def\csname cvd@ext1.ext1|det_calibrated|audioseal_streaming_a0.5|payload16|f5tts|P2\endcsname{298}
\expandafter\def\csname cv@ext1.ext1|det_calibrated|audioseal_streaming_a0.5|payload16|f5tts|P2+A\endcsname{0}
\expandafter\def\csname cvlo@ext1.ext1|det_calibrated|audioseal_streaming_a0.5|payload16|f5tts|P2+A\endcsname{0}
\expandafter\def\csname cvhi@ext1.ext1|det_calibrated|audioseal_streaming_a0.5|payload16|f5tts|P2+A\endcsname{0}
\expandafter\def\csname cvn@ext1.ext1|det_calibrated|audioseal_streaming_a0.5|payload16|f5tts|P2+A\endcsname{0}
\expandafter\def\csname cvd@ext1.ext1|det_calibrated|audioseal_streaming_a0.5|payload16|f5tts|P2+A\endcsname{298}
\expandafter\def\csname cv@ext1.ext1|det_calibrated|audioseal_streaming_a0.5|payload16|f5tts|P3\endcsname{0}
\expandafter\def\csname cvlo@ext1.ext1|det_calibrated|audioseal_streaming_a0.5|payload16|f5tts|P3\endcsname{0}
\expandafter\def\csname cvhi@ext1.ext1|det_calibrated|audioseal_streaming_a0.5|payload16|f5tts|P3\endcsname{0}
\expandafter\def\csname cvn@ext1.ext1|det_calibrated|audioseal_streaming_a0.5|payload16|f5tts|P3\endcsname{0}
\expandafter\def\csname cvd@ext1.ext1|det_calibrated|audioseal_streaming_a0.5|payload16|f5tts|P3\endcsname{298}
\expandafter\def\csname cv@ext1.ext1|det_calibrated|audioseal_streaming_a0.5|payload16|f5tts|P3+A\endcsname{0}
\expandafter\def\csname cvlo@ext1.ext1|det_calibrated|audioseal_streaming_a0.5|payload16|f5tts|P3+A\endcsname{0}
\expandafter\def\csname cvhi@ext1.ext1|det_calibrated|audioseal_streaming_a0.5|payload16|f5tts|P3+A\endcsname{0}
\expandafter\def\csname cvn@ext1.ext1|det_calibrated|audioseal_streaming_a0.5|payload16|f5tts|P3+A\endcsname{0}
\expandafter\def\csname cvd@ext1.ext1|det_calibrated|audioseal_streaming_a0.5|payload16|f5tts|P3+A\endcsname{298}
\expandafter\def\csname cv@ext1.ext1|det_calibrated|audioseal_streaming_a0.5|payload16|f5tts|P4a\endcsname{0}
\expandafter\def\csname cvlo@ext1.ext1|det_calibrated|audioseal_streaming_a0.5|payload16|f5tts|P4a\endcsname{0}
\expandafter\def\csname cvhi@ext1.ext1|det_calibrated|audioseal_streaming_a0.5|payload16|f5tts|P4a\endcsname{0}
\expandafter\def\csname cvn@ext1.ext1|det_calibrated|audioseal_streaming_a0.5|payload16|f5tts|P4a\endcsname{0}
\expandafter\def\csname cvd@ext1.ext1|det_calibrated|audioseal_streaming_a0.5|payload16|f5tts|P4a\endcsname{298}
\expandafter\def\csname cv@ext1.ext1|det_calibrated|audioseal_streaming_a0.5|payload16|f5tts|P4a+A\endcsname{0}
\expandafter\def\csname cvlo@ext1.ext1|det_calibrated|audioseal_streaming_a0.5|payload16|f5tts|P4a+A\endcsname{0}
\expandafter\def\csname cvhi@ext1.ext1|det_calibrated|audioseal_streaming_a0.5|payload16|f5tts|P4a+A\endcsname{0}
\expandafter\def\csname cvn@ext1.ext1|det_calibrated|audioseal_streaming_a0.5|payload16|f5tts|P4a+A\endcsname{0}
\expandafter\def\csname cvd@ext1.ext1|det_calibrated|audioseal_streaming_a0.5|payload16|f5tts|P4a+A\endcsname{298}
\expandafter\def\csname cv@ext1.ext1|det_calibrated|audioseal_streaming_a0.5|presence|chatterbox|C0\endcsname{1}
\expandafter\def\csname cvlo@ext1.ext1|det_calibrated|audioseal_streaming_a0.5|presence|chatterbox|C0\endcsname{1}
\expandafter\def\csname cvhi@ext1.ext1|det_calibrated|audioseal_streaming_a0.5|presence|chatterbox|C0\endcsname{1}
\expandafter\def\csname cvn@ext1.ext1|det_calibrated|audioseal_streaming_a0.5|presence|chatterbox|C0\endcsname{300}
\expandafter\def\csname cvd@ext1.ext1|det_calibrated|audioseal_streaming_a0.5|presence|chatterbox|C0\endcsname{300}
\expandafter\def\csname cv@ext1.ext1|det_calibrated|audioseal_streaming_a0.5|presence|chatterbox|P1\endcsname{0}
\expandafter\def\csname cvlo@ext1.ext1|det_calibrated|audioseal_streaming_a0.5|presence|chatterbox|P1\endcsname{0}
\expandafter\def\csname cvhi@ext1.ext1|det_calibrated|audioseal_streaming_a0.5|presence|chatterbox|P1\endcsname{0}
\expandafter\def\csname cvn@ext1.ext1|det_calibrated|audioseal_streaming_a0.5|presence|chatterbox|P1\endcsname{0}
\expandafter\def\csname cvd@ext1.ext1|det_calibrated|audioseal_streaming_a0.5|presence|chatterbox|P1\endcsname{300}
\expandafter\def\csname cv@ext1.ext1|det_calibrated|audioseal_streaming_a0.5|presence|chatterbox|P1+A\endcsname{0.0033}
\expandafter\def\csname cvlo@ext1.ext1|det_calibrated|audioseal_streaming_a0.5|presence|chatterbox|P1+A\endcsname{0}
\expandafter\def\csname cvhi@ext1.ext1|det_calibrated|audioseal_streaming_a0.5|presence|chatterbox|P1+A\endcsname{0.0101}
\expandafter\def\csname cvn@ext1.ext1|det_calibrated|audioseal_streaming_a0.5|presence|chatterbox|P1+A\endcsname{1}
\expandafter\def\csname cvd@ext1.ext1|det_calibrated|audioseal_streaming_a0.5|presence|chatterbox|P1+A\endcsname{300}
\expandafter\def\csname cv@ext1.ext1|det_calibrated|audioseal_streaming_a0.5|presence|chatterbox|P2\endcsname{0.937}
\expandafter\def\csname cvlo@ext1.ext1|det_calibrated|audioseal_streaming_a0.5|presence|chatterbox|P2\endcsname{0.906}
\expandafter\def\csname cvhi@ext1.ext1|det_calibrated|audioseal_streaming_a0.5|presence|chatterbox|P2\endcsname{0.964}
\expandafter\def\csname cvn@ext1.ext1|det_calibrated|audioseal_streaming_a0.5|presence|chatterbox|P2\endcsname{281}
\expandafter\def\csname cvd@ext1.ext1|det_calibrated|audioseal_streaming_a0.5|presence|chatterbox|P2\endcsname{300}
\expandafter\def\csname cv@ext1.ext1|det_calibrated|audioseal_streaming_a0.5|presence|chatterbox|P2+A\endcsname{0}
\expandafter\def\csname cvlo@ext1.ext1|det_calibrated|audioseal_streaming_a0.5|presence|chatterbox|P2+A\endcsname{0}
\expandafter\def\csname cvhi@ext1.ext1|det_calibrated|audioseal_streaming_a0.5|presence|chatterbox|P2+A\endcsname{0}
\expandafter\def\csname cvn@ext1.ext1|det_calibrated|audioseal_streaming_a0.5|presence|chatterbox|P2+A\endcsname{0}
\expandafter\def\csname cvd@ext1.ext1|det_calibrated|audioseal_streaming_a0.5|presence|chatterbox|P2+A\endcsname{300}
\expandafter\def\csname cv@ext1.ext1|det_calibrated|audioseal_streaming_a0.5|presence|chatterbox|P3\endcsname{0}
\expandafter\def\csname cvlo@ext1.ext1|det_calibrated|audioseal_streaming_a0.5|presence|chatterbox|P3\endcsname{0}
\expandafter\def\csname cvhi@ext1.ext1|det_calibrated|audioseal_streaming_a0.5|presence|chatterbox|P3\endcsname{0}
\expandafter\def\csname cvn@ext1.ext1|det_calibrated|audioseal_streaming_a0.5|presence|chatterbox|P3\endcsname{0}
\expandafter\def\csname cvd@ext1.ext1|det_calibrated|audioseal_streaming_a0.5|presence|chatterbox|P3\endcsname{300}
\expandafter\def\csname cv@ext1.ext1|det_calibrated|audioseal_streaming_a0.5|presence|chatterbox|P3+A\endcsname{0}
\expandafter\def\csname cvlo@ext1.ext1|det_calibrated|audioseal_streaming_a0.5|presence|chatterbox|P3+A\endcsname{0}
\expandafter\def\csname cvhi@ext1.ext1|det_calibrated|audioseal_streaming_a0.5|presence|chatterbox|P3+A\endcsname{0}
\expandafter\def\csname cvn@ext1.ext1|det_calibrated|audioseal_streaming_a0.5|presence|chatterbox|P3+A\endcsname{0}
\expandafter\def\csname cvd@ext1.ext1|det_calibrated|audioseal_streaming_a0.5|presence|chatterbox|P3+A\endcsname{300}
\expandafter\def\csname cv@ext1.ext1|det_calibrated|audioseal_streaming_a0.5|presence|chatterbox|P4a\endcsname{0}
\expandafter\def\csname cvlo@ext1.ext1|det_calibrated|audioseal_streaming_a0.5|presence|chatterbox|P4a\endcsname{0}
\expandafter\def\csname cvhi@ext1.ext1|det_calibrated|audioseal_streaming_a0.5|presence|chatterbox|P4a\endcsname{0}
\expandafter\def\csname cvn@ext1.ext1|det_calibrated|audioseal_streaming_a0.5|presence|chatterbox|P4a\endcsname{0}
\expandafter\def\csname cvd@ext1.ext1|det_calibrated|audioseal_streaming_a0.5|presence|chatterbox|P4a\endcsname{300}
\expandafter\def\csname cv@ext1.ext1|det_calibrated|audioseal_streaming_a0.5|presence|chatterbox|P4a+A\endcsname{0}
\expandafter\def\csname cvlo@ext1.ext1|det_calibrated|audioseal_streaming_a0.5|presence|chatterbox|P4a+A\endcsname{0}
\expandafter\def\csname cvhi@ext1.ext1|det_calibrated|audioseal_streaming_a0.5|presence|chatterbox|P4a+A\endcsname{0}
\expandafter\def\csname cvn@ext1.ext1|det_calibrated|audioseal_streaming_a0.5|presence|chatterbox|P4a+A\endcsname{0}
\expandafter\def\csname cvd@ext1.ext1|det_calibrated|audioseal_streaming_a0.5|presence|chatterbox|P4a+A\endcsname{300}
\expandafter\def\csname cv@ext1.ext1|det_calibrated|audioseal_streaming_a0.5|presence|cosyvoice2|C0\endcsname{1}
\expandafter\def\csname cvlo@ext1.ext1|det_calibrated|audioseal_streaming_a0.5|presence|cosyvoice2|C0\endcsname{1}
\expandafter\def\csname cvhi@ext1.ext1|det_calibrated|audioseal_streaming_a0.5|presence|cosyvoice2|C0\endcsname{1}
\expandafter\def\csname cvn@ext1.ext1|det_calibrated|audioseal_streaming_a0.5|presence|cosyvoice2|C0\endcsname{300}
\expandafter\def\csname cvd@ext1.ext1|det_calibrated|audioseal_streaming_a0.5|presence|cosyvoice2|C0\endcsname{300}
\expandafter\def\csname cv@ext1.ext1|det_calibrated|audioseal_streaming_a0.5|presence|cosyvoice2|P1\endcsname{0}
\expandafter\def\csname cvlo@ext1.ext1|det_calibrated|audioseal_streaming_a0.5|presence|cosyvoice2|P1\endcsname{0}
\expandafter\def\csname cvhi@ext1.ext1|det_calibrated|audioseal_streaming_a0.5|presence|cosyvoice2|P1\endcsname{0}
\expandafter\def\csname cvn@ext1.ext1|det_calibrated|audioseal_streaming_a0.5|presence|cosyvoice2|P1\endcsname{0}
\expandafter\def\csname cvd@ext1.ext1|det_calibrated|audioseal_streaming_a0.5|presence|cosyvoice2|P1\endcsname{300}
\expandafter\def\csname cv@ext1.ext1|det_calibrated|audioseal_streaming_a0.5|presence|cosyvoice2|P1+A\endcsname{0.0033}
\expandafter\def\csname cvlo@ext1.ext1|det_calibrated|audioseal_streaming_a0.5|presence|cosyvoice2|P1+A\endcsname{0}
\expandafter\def\csname cvhi@ext1.ext1|det_calibrated|audioseal_streaming_a0.5|presence|cosyvoice2|P1+A\endcsname{0.0102}
\expandafter\def\csname cvn@ext1.ext1|det_calibrated|audioseal_streaming_a0.5|presence|cosyvoice2|P1+A\endcsname{1}
\expandafter\def\csname cvd@ext1.ext1|det_calibrated|audioseal_streaming_a0.5|presence|cosyvoice2|P1+A\endcsname{300}
\expandafter\def\csname cv@ext1.ext1|det_calibrated|audioseal_streaming_a0.5|presence|cosyvoice2|P2\endcsname{0.98}
\expandafter\def\csname cvlo@ext1.ext1|det_calibrated|audioseal_streaming_a0.5|presence|cosyvoice2|P2\endcsname{0.963}
\expandafter\def\csname cvhi@ext1.ext1|det_calibrated|audioseal_streaming_a0.5|presence|cosyvoice2|P2\endcsname{0.993}
\expandafter\def\csname cvn@ext1.ext1|det_calibrated|audioseal_streaming_a0.5|presence|cosyvoice2|P2\endcsname{294}
\expandafter\def\csname cvd@ext1.ext1|det_calibrated|audioseal_streaming_a0.5|presence|cosyvoice2|P2\endcsname{300}
\expandafter\def\csname cv@ext1.ext1|det_calibrated|audioseal_streaming_a0.5|presence|cosyvoice2|P2+A\endcsname{0}
\expandafter\def\csname cvlo@ext1.ext1|det_calibrated|audioseal_streaming_a0.5|presence|cosyvoice2|P2+A\endcsname{0}
\expandafter\def\csname cvhi@ext1.ext1|det_calibrated|audioseal_streaming_a0.5|presence|cosyvoice2|P2+A\endcsname{0}
\expandafter\def\csname cvn@ext1.ext1|det_calibrated|audioseal_streaming_a0.5|presence|cosyvoice2|P2+A\endcsname{0}
\expandafter\def\csname cvd@ext1.ext1|det_calibrated|audioseal_streaming_a0.5|presence|cosyvoice2|P2+A\endcsname{300}
\expandafter\def\csname cv@ext1.ext1|det_calibrated|audioseal_streaming_a0.5|presence|cosyvoice2|P3\endcsname{0}
\expandafter\def\csname cvlo@ext1.ext1|det_calibrated|audioseal_streaming_a0.5|presence|cosyvoice2|P3\endcsname{0}
\expandafter\def\csname cvhi@ext1.ext1|det_calibrated|audioseal_streaming_a0.5|presence|cosyvoice2|P3\endcsname{0}
\expandafter\def\csname cvn@ext1.ext1|det_calibrated|audioseal_streaming_a0.5|presence|cosyvoice2|P3\endcsname{0}
\expandafter\def\csname cvd@ext1.ext1|det_calibrated|audioseal_streaming_a0.5|presence|cosyvoice2|P3\endcsname{300}
\expandafter\def\csname cv@ext1.ext1|det_calibrated|audioseal_streaming_a0.5|presence|cosyvoice2|P3+A\endcsname{0}
\expandafter\def\csname cvlo@ext1.ext1|det_calibrated|audioseal_streaming_a0.5|presence|cosyvoice2|P3+A\endcsname{0}
\expandafter\def\csname cvhi@ext1.ext1|det_calibrated|audioseal_streaming_a0.5|presence|cosyvoice2|P3+A\endcsname{0}
\expandafter\def\csname cvn@ext1.ext1|det_calibrated|audioseal_streaming_a0.5|presence|cosyvoice2|P3+A\endcsname{0}
\expandafter\def\csname cvd@ext1.ext1|det_calibrated|audioseal_streaming_a0.5|presence|cosyvoice2|P3+A\endcsname{300}
\expandafter\def\csname cv@ext1.ext1|det_calibrated|audioseal_streaming_a0.5|presence|cosyvoice2|P4a\endcsname{0}
\expandafter\def\csname cvlo@ext1.ext1|det_calibrated|audioseal_streaming_a0.5|presence|cosyvoice2|P4a\endcsname{0}
\expandafter\def\csname cvhi@ext1.ext1|det_calibrated|audioseal_streaming_a0.5|presence|cosyvoice2|P4a\endcsname{0}
\expandafter\def\csname cvn@ext1.ext1|det_calibrated|audioseal_streaming_a0.5|presence|cosyvoice2|P4a\endcsname{0}
\expandafter\def\csname cvd@ext1.ext1|det_calibrated|audioseal_streaming_a0.5|presence|cosyvoice2|P4a\endcsname{300}
\expandafter\def\csname cv@ext1.ext1|det_calibrated|audioseal_streaming_a0.5|presence|cosyvoice2|P4a+A\endcsname{0}
\expandafter\def\csname cvlo@ext1.ext1|det_calibrated|audioseal_streaming_a0.5|presence|cosyvoice2|P4a+A\endcsname{0}
\expandafter\def\csname cvhi@ext1.ext1|det_calibrated|audioseal_streaming_a0.5|presence|cosyvoice2|P4a+A\endcsname{0}
\expandafter\def\csname cvn@ext1.ext1|det_calibrated|audioseal_streaming_a0.5|presence|cosyvoice2|P4a+A\endcsname{0}
\expandafter\def\csname cvd@ext1.ext1|det_calibrated|audioseal_streaming_a0.5|presence|cosyvoice2|P4a+A\endcsname{300}
\expandafter\def\csname cv@ext1.ext1|det_calibrated|audioseal_streaming_a0.5|presence|f5tts|C0\endcsname{1}
\expandafter\def\csname cvlo@ext1.ext1|det_calibrated|audioseal_streaming_a0.5|presence|f5tts|C0\endcsname{1}
\expandafter\def\csname cvhi@ext1.ext1|det_calibrated|audioseal_streaming_a0.5|presence|f5tts|C0\endcsname{1}
\expandafter\def\csname cvn@ext1.ext1|det_calibrated|audioseal_streaming_a0.5|presence|f5tts|C0\endcsname{298}
\expandafter\def\csname cvd@ext1.ext1|det_calibrated|audioseal_streaming_a0.5|presence|f5tts|C0\endcsname{298}
\expandafter\def\csname cv@ext1.ext1|det_calibrated|audioseal_streaming_a0.5|presence|f5tts|P1\endcsname{0}
\expandafter\def\csname cvlo@ext1.ext1|det_calibrated|audioseal_streaming_a0.5|presence|f5tts|P1\endcsname{0}
\expandafter\def\csname cvhi@ext1.ext1|det_calibrated|audioseal_streaming_a0.5|presence|f5tts|P1\endcsname{0}
\expandafter\def\csname cvn@ext1.ext1|det_calibrated|audioseal_streaming_a0.5|presence|f5tts|P1\endcsname{0}
\expandafter\def\csname cvd@ext1.ext1|det_calibrated|audioseal_streaming_a0.5|presence|f5tts|P1\endcsname{298}
\expandafter\def\csname cv@ext1.ext1|det_calibrated|audioseal_streaming_a0.5|presence|f5tts|P1+A\endcsname{0}
\expandafter\def\csname cvlo@ext1.ext1|det_calibrated|audioseal_streaming_a0.5|presence|f5tts|P1+A\endcsname{0}
\expandafter\def\csname cvhi@ext1.ext1|det_calibrated|audioseal_streaming_a0.5|presence|f5tts|P1+A\endcsname{0}
\expandafter\def\csname cvn@ext1.ext1|det_calibrated|audioseal_streaming_a0.5|presence|f5tts|P1+A\endcsname{0}
\expandafter\def\csname cvd@ext1.ext1|det_calibrated|audioseal_streaming_a0.5|presence|f5tts|P1+A\endcsname{298}
\expandafter\def\csname cv@ext1.ext1|det_calibrated|audioseal_streaming_a0.5|presence|f5tts|P2\endcsname{0.758}
\expandafter\def\csname cvlo@ext1.ext1|det_calibrated|audioseal_streaming_a0.5|presence|f5tts|P2\endcsname{0.702}
\expandafter\def\csname cvhi@ext1.ext1|det_calibrated|audioseal_streaming_a0.5|presence|f5tts|P2\endcsname{0.812}
\expandafter\def\csname cvn@ext1.ext1|det_calibrated|audioseal_streaming_a0.5|presence|f5tts|P2\endcsname{226}
\expandafter\def\csname cvd@ext1.ext1|det_calibrated|audioseal_streaming_a0.5|presence|f5tts|P2\endcsname{298}
\expandafter\def\csname cv@ext1.ext1|det_calibrated|audioseal_streaming_a0.5|presence|f5tts|P2+A\endcsname{0}
\expandafter\def\csname cvlo@ext1.ext1|det_calibrated|audioseal_streaming_a0.5|presence|f5tts|P2+A\endcsname{0}
\expandafter\def\csname cvhi@ext1.ext1|det_calibrated|audioseal_streaming_a0.5|presence|f5tts|P2+A\endcsname{0}
\expandafter\def\csname cvn@ext1.ext1|det_calibrated|audioseal_streaming_a0.5|presence|f5tts|P2+A\endcsname{0}
\expandafter\def\csname cvd@ext1.ext1|det_calibrated|audioseal_streaming_a0.5|presence|f5tts|P2+A\endcsname{298}
\expandafter\def\csname cv@ext1.ext1|det_calibrated|audioseal_streaming_a0.5|presence|f5tts|P3\endcsname{0}
\expandafter\def\csname cvlo@ext1.ext1|det_calibrated|audioseal_streaming_a0.5|presence|f5tts|P3\endcsname{0}
\expandafter\def\csname cvhi@ext1.ext1|det_calibrated|audioseal_streaming_a0.5|presence|f5tts|P3\endcsname{0}
\expandafter\def\csname cvn@ext1.ext1|det_calibrated|audioseal_streaming_a0.5|presence|f5tts|P3\endcsname{0}
\expandafter\def\csname cvd@ext1.ext1|det_calibrated|audioseal_streaming_a0.5|presence|f5tts|P3\endcsname{298}
\expandafter\def\csname cv@ext1.ext1|det_calibrated|audioseal_streaming_a0.5|presence|f5tts|P3+A\endcsname{0}
\expandafter\def\csname cvlo@ext1.ext1|det_calibrated|audioseal_streaming_a0.5|presence|f5tts|P3+A\endcsname{0}
\expandafter\def\csname cvhi@ext1.ext1|det_calibrated|audioseal_streaming_a0.5|presence|f5tts|P3+A\endcsname{0}
\expandafter\def\csname cvn@ext1.ext1|det_calibrated|audioseal_streaming_a0.5|presence|f5tts|P3+A\endcsname{0}
\expandafter\def\csname cvd@ext1.ext1|det_calibrated|audioseal_streaming_a0.5|presence|f5tts|P3+A\endcsname{298}
\expandafter\def\csname cv@ext1.ext1|det_calibrated|audioseal_streaming_a0.5|presence|f5tts|P4a\endcsname{0}
\expandafter\def\csname cvlo@ext1.ext1|det_calibrated|audioseal_streaming_a0.5|presence|f5tts|P4a\endcsname{0}
\expandafter\def\csname cvhi@ext1.ext1|det_calibrated|audioseal_streaming_a0.5|presence|f5tts|P4a\endcsname{0}
\expandafter\def\csname cvn@ext1.ext1|det_calibrated|audioseal_streaming_a0.5|presence|f5tts|P4a\endcsname{0}
\expandafter\def\csname cvd@ext1.ext1|det_calibrated|audioseal_streaming_a0.5|presence|f5tts|P4a\endcsname{298}
\expandafter\def\csname cv@ext1.ext1|det_calibrated|audioseal_streaming_a0.5|presence|f5tts|P4a+A\endcsname{0}
\expandafter\def\csname cvlo@ext1.ext1|det_calibrated|audioseal_streaming_a0.5|presence|f5tts|P4a+A\endcsname{0}
\expandafter\def\csname cvhi@ext1.ext1|det_calibrated|audioseal_streaming_a0.5|presence|f5tts|P4a+A\endcsname{0}
\expandafter\def\csname cvn@ext1.ext1|det_calibrated|audioseal_streaming_a0.5|presence|f5tts|P4a+A\endcsname{0}
\expandafter\def\csname cvd@ext1.ext1|det_calibrated|audioseal_streaming_a0.5|presence|f5tts|P4a+A\endcsname{298}
\expandafter\def\csname cv@ext1.ext1|det_calibrated|aware_tol9|payload20|chatterbox|C0\endcsname{1}
\expandafter\def\csname cvlo@ext1.ext1|det_calibrated|aware_tol9|payload20|chatterbox|C0\endcsname{1}
\expandafter\def\csname cvhi@ext1.ext1|det_calibrated|aware_tol9|payload20|chatterbox|C0\endcsname{1}
\expandafter\def\csname cvn@ext1.ext1|det_calibrated|aware_tol9|payload20|chatterbox|C0\endcsname{300}
\expandafter\def\csname cvd@ext1.ext1|det_calibrated|aware_tol9|payload20|chatterbox|C0\endcsname{300}
\expandafter\def\csname cv@ext1.ext1|det_calibrated|aware_tol9|payload20|chatterbox|P1\endcsname{0.58}
\expandafter\def\csname cvlo@ext1.ext1|det_calibrated|aware_tol9|payload20|chatterbox|P1\endcsname{0.521}
\expandafter\def\csname cvhi@ext1.ext1|det_calibrated|aware_tol9|payload20|chatterbox|P1\endcsname{0.637}
\expandafter\def\csname cvn@ext1.ext1|det_calibrated|aware_tol9|payload20|chatterbox|P1\endcsname{174}
\expandafter\def\csname cvd@ext1.ext1|det_calibrated|aware_tol9|payload20|chatterbox|P1\endcsname{300}
\expandafter\def\csname cv@ext1.ext1|det_calibrated|aware_tol9|payload20|chatterbox|P1+A\endcsname{0.513}
\expandafter\def\csname cvlo@ext1.ext1|det_calibrated|aware_tol9|payload20|chatterbox|P1+A\endcsname{0.453}
\expandafter\def\csname cvhi@ext1.ext1|det_calibrated|aware_tol9|payload20|chatterbox|P1+A\endcsname{0.577}
\expandafter\def\csname cvn@ext1.ext1|det_calibrated|aware_tol9|payload20|chatterbox|P1+A\endcsname{154}
\expandafter\def\csname cvd@ext1.ext1|det_calibrated|aware_tol9|payload20|chatterbox|P1+A\endcsname{300}
\expandafter\def\csname cv@ext1.ext1|det_calibrated|aware_tol9|payload20|chatterbox|P2\endcsname{0.573}
\expandafter\def\csname cvlo@ext1.ext1|det_calibrated|aware_tol9|payload20|chatterbox|P2\endcsname{0.517}
\expandafter\def\csname cvhi@ext1.ext1|det_calibrated|aware_tol9|payload20|chatterbox|P2\endcsname{0.63}
\expandafter\def\csname cvn@ext1.ext1|det_calibrated|aware_tol9|payload20|chatterbox|P2\endcsname{172}
\expandafter\def\csname cvd@ext1.ext1|det_calibrated|aware_tol9|payload20|chatterbox|P2\endcsname{300}
\expandafter\def\csname cv@ext1.ext1|det_calibrated|aware_tol9|payload20|chatterbox|P2+A\endcsname{0.443}
\expandafter\def\csname cvlo@ext1.ext1|det_calibrated|aware_tol9|payload20|chatterbox|P2+A\endcsname{0.378}
\expandafter\def\csname cvhi@ext1.ext1|det_calibrated|aware_tol9|payload20|chatterbox|P2+A\endcsname{0.512}
\expandafter\def\csname cvn@ext1.ext1|det_calibrated|aware_tol9|payload20|chatterbox|P2+A\endcsname{133}
\expandafter\def\csname cvd@ext1.ext1|det_calibrated|aware_tol9|payload20|chatterbox|P2+A\endcsname{300}
\expandafter\def\csname cv@ext1.ext1|det_calibrated|aware_tol9|payload20|chatterbox|P3\endcsname{0.663}
\expandafter\def\csname cvlo@ext1.ext1|det_calibrated|aware_tol9|payload20|chatterbox|P3\endcsname{0.609}
\expandafter\def\csname cvhi@ext1.ext1|det_calibrated|aware_tol9|payload20|chatterbox|P3\endcsname{0.717}
\expandafter\def\csname cvn@ext1.ext1|det_calibrated|aware_tol9|payload20|chatterbox|P3\endcsname{199}
\expandafter\def\csname cvd@ext1.ext1|det_calibrated|aware_tol9|payload20|chatterbox|P3\endcsname{300}
\expandafter\def\csname cv@ext1.ext1|det_calibrated|aware_tol9|payload20|chatterbox|P3+A\endcsname{0.44}
\expandafter\def\csname cvlo@ext1.ext1|det_calibrated|aware_tol9|payload20|chatterbox|P3+A\endcsname{0.385}
\expandafter\def\csname cvhi@ext1.ext1|det_calibrated|aware_tol9|payload20|chatterbox|P3+A\endcsname{0.497}
\expandafter\def\csname cvn@ext1.ext1|det_calibrated|aware_tol9|payload20|chatterbox|P3+A\endcsname{132}
\expandafter\def\csname cvd@ext1.ext1|det_calibrated|aware_tol9|payload20|chatterbox|P3+A\endcsname{300}
\expandafter\def\csname cv@ext1.ext1|det_calibrated|aware_tol9|payload20|chatterbox|P4a\endcsname{0.26}
\expandafter\def\csname cvlo@ext1.ext1|det_calibrated|aware_tol9|payload20|chatterbox|P4a\endcsname{0.205}
\expandafter\def\csname cvhi@ext1.ext1|det_calibrated|aware_tol9|payload20|chatterbox|P4a\endcsname{0.317}
\expandafter\def\csname cvn@ext1.ext1|det_calibrated|aware_tol9|payload20|chatterbox|P4a\endcsname{78}
\expandafter\def\csname cvd@ext1.ext1|det_calibrated|aware_tol9|payload20|chatterbox|P4a\endcsname{300}
\expandafter\def\csname cv@ext1.ext1|det_calibrated|aware_tol9|payload20|chatterbox|P4a+A\endcsname{0.117}
\expandafter\def\csname cvlo@ext1.ext1|det_calibrated|aware_tol9|payload20|chatterbox|P4a+A\endcsname{0.0777}
\expandafter\def\csname cvhi@ext1.ext1|det_calibrated|aware_tol9|payload20|chatterbox|P4a+A\endcsname{0.163}
\expandafter\def\csname cvn@ext1.ext1|det_calibrated|aware_tol9|payload20|chatterbox|P4a+A\endcsname{35}
\expandafter\def\csname cvd@ext1.ext1|det_calibrated|aware_tol9|payload20|chatterbox|P4a+A\endcsname{300}
\expandafter\def\csname cv@ext1.ext1|det_calibrated|aware_tol9|payload20|cosyvoice2|C0\endcsname{1}
\expandafter\def\csname cvlo@ext1.ext1|det_calibrated|aware_tol9|payload20|cosyvoice2|C0\endcsname{1}
\expandafter\def\csname cvhi@ext1.ext1|det_calibrated|aware_tol9|payload20|cosyvoice2|C0\endcsname{1}
\expandafter\def\csname cvn@ext1.ext1|det_calibrated|aware_tol9|payload20|cosyvoice2|C0\endcsname{300}
\expandafter\def\csname cvd@ext1.ext1|det_calibrated|aware_tol9|payload20|cosyvoice2|C0\endcsname{300}
\expandafter\def\csname cv@ext1.ext1|det_calibrated|aware_tol9|payload20|cosyvoice2|P1\endcsname{0.523}
\expandafter\def\csname cvlo@ext1.ext1|det_calibrated|aware_tol9|payload20|cosyvoice2|P1\endcsname{0.464}
\expandafter\def\csname cvhi@ext1.ext1|det_calibrated|aware_tol9|payload20|cosyvoice2|P1\endcsname{0.582}
\expandafter\def\csname cvn@ext1.ext1|det_calibrated|aware_tol9|payload20|cosyvoice2|P1\endcsname{157}
\expandafter\def\csname cvd@ext1.ext1|det_calibrated|aware_tol9|payload20|cosyvoice2|P1\endcsname{300}
\expandafter\def\csname cv@ext1.ext1|det_calibrated|aware_tol9|payload20|cosyvoice2|P1+A\endcsname{0.547}
\expandafter\def\csname cvlo@ext1.ext1|det_calibrated|aware_tol9|payload20|cosyvoice2|P1+A\endcsname{0.487}
\expandafter\def\csname cvhi@ext1.ext1|det_calibrated|aware_tol9|payload20|cosyvoice2|P1+A\endcsname{0.603}
\expandafter\def\csname cvn@ext1.ext1|det_calibrated|aware_tol9|payload20|cosyvoice2|P1+A\endcsname{164}
\expandafter\def\csname cvd@ext1.ext1|det_calibrated|aware_tol9|payload20|cosyvoice2|P1+A\endcsname{300}
\expandafter\def\csname cv@ext1.ext1|det_calibrated|aware_tol9|payload20|cosyvoice2|P2\endcsname{0.553}
\expandafter\def\csname cvlo@ext1.ext1|det_calibrated|aware_tol9|payload20|cosyvoice2|P2\endcsname{0.49}
\expandafter\def\csname cvhi@ext1.ext1|det_calibrated|aware_tol9|payload20|cosyvoice2|P2\endcsname{0.617}
\expandafter\def\csname cvn@ext1.ext1|det_calibrated|aware_tol9|payload20|cosyvoice2|P2\endcsname{166}
\expandafter\def\csname cvd@ext1.ext1|det_calibrated|aware_tol9|payload20|cosyvoice2|P2\endcsname{300}
\expandafter\def\csname cv@ext1.ext1|det_calibrated|aware_tol9|payload20|cosyvoice2|P2+A\endcsname{0.463}
\expandafter\def\csname cvlo@ext1.ext1|det_calibrated|aware_tol9|payload20|cosyvoice2|P2+A\endcsname{0.404}
\expandafter\def\csname cvhi@ext1.ext1|det_calibrated|aware_tol9|payload20|cosyvoice2|P2+A\endcsname{0.522}
\expandafter\def\csname cvn@ext1.ext1|det_calibrated|aware_tol9|payload20|cosyvoice2|P2+A\endcsname{139}
\expandafter\def\csname cvd@ext1.ext1|det_calibrated|aware_tol9|payload20|cosyvoice2|P2+A\endcsname{300}
\expandafter\def\csname cv@ext1.ext1|det_calibrated|aware_tol9|payload20|cosyvoice2|P3\endcsname{0.623}
\expandafter\def\csname cvlo@ext1.ext1|det_calibrated|aware_tol9|payload20|cosyvoice2|P3\endcsname{0.565}
\expandafter\def\csname cvhi@ext1.ext1|det_calibrated|aware_tol9|payload20|cosyvoice2|P3\endcsname{0.686}
\expandafter\def\csname cvn@ext1.ext1|det_calibrated|aware_tol9|payload20|cosyvoice2|P3\endcsname{187}
\expandafter\def\csname cvd@ext1.ext1|det_calibrated|aware_tol9|payload20|cosyvoice2|P3\endcsname{300}
\expandafter\def\csname cv@ext1.ext1|det_calibrated|aware_tol9|payload20|cosyvoice2|P3+A\endcsname{0.407}
\expandafter\def\csname cvlo@ext1.ext1|det_calibrated|aware_tol9|payload20|cosyvoice2|P3+A\endcsname{0.346}
\expandafter\def\csname cvhi@ext1.ext1|det_calibrated|aware_tol9|payload20|cosyvoice2|P3+A\endcsname{0.468}
\expandafter\def\csname cvn@ext1.ext1|det_calibrated|aware_tol9|payload20|cosyvoice2|P3+A\endcsname{122}
\expandafter\def\csname cvd@ext1.ext1|det_calibrated|aware_tol9|payload20|cosyvoice2|P3+A\endcsname{300}
\expandafter\def\csname cv@ext1.ext1|det_calibrated|aware_tol9|payload20|cosyvoice2|P4a\endcsname{0.273}
\expandafter\def\csname cvlo@ext1.ext1|det_calibrated|aware_tol9|payload20|cosyvoice2|P4a\endcsname{0.218}
\expandafter\def\csname cvhi@ext1.ext1|det_calibrated|aware_tol9|payload20|cosyvoice2|P4a\endcsname{0.332}
\expandafter\def\csname cvn@ext1.ext1|det_calibrated|aware_tol9|payload20|cosyvoice2|P4a\endcsname{82}
\expandafter\def\csname cvd@ext1.ext1|det_calibrated|aware_tol9|payload20|cosyvoice2|P4a\endcsname{300}
\expandafter\def\csname cv@ext1.ext1|det_calibrated|aware_tol9|payload20|cosyvoice2|P4a+A\endcsname{0.14}
\expandafter\def\csname cvlo@ext1.ext1|det_calibrated|aware_tol9|payload20|cosyvoice2|P4a+A\endcsname{0.103}
\expandafter\def\csname cvhi@ext1.ext1|det_calibrated|aware_tol9|payload20|cosyvoice2|P4a+A\endcsname{0.18}
\expandafter\def\csname cvn@ext1.ext1|det_calibrated|aware_tol9|payload20|cosyvoice2|P4a+A\endcsname{42}
\expandafter\def\csname cvd@ext1.ext1|det_calibrated|aware_tol9|payload20|cosyvoice2|P4a+A\endcsname{300}
\expandafter\def\csname cv@ext1.ext1|det_calibrated|aware_tol9|payload20|f5tts|C0\endcsname{0.997}
\expandafter\def\csname cvlo@ext1.ext1|det_calibrated|aware_tol9|payload20|f5tts|C0\endcsname{0.99}
\expandafter\def\csname cvhi@ext1.ext1|det_calibrated|aware_tol9|payload20|f5tts|C0\endcsname{1}
\expandafter\def\csname cvn@ext1.ext1|det_calibrated|aware_tol9|payload20|f5tts|C0\endcsname{297}
\expandafter\def\csname cvd@ext1.ext1|det_calibrated|aware_tol9|payload20|f5tts|C0\endcsname{298}
\expandafter\def\csname cv@ext1.ext1|det_calibrated|aware_tol9|payload20|f5tts|P1\endcsname{0.554}
\expandafter\def\csname cvlo@ext1.ext1|det_calibrated|aware_tol9|payload20|f5tts|P1\endcsname{0.487}
\expandafter\def\csname cvhi@ext1.ext1|det_calibrated|aware_tol9|payload20|f5tts|P1\endcsname{0.617}
\expandafter\def\csname cvn@ext1.ext1|det_calibrated|aware_tol9|payload20|f5tts|P1\endcsname{165}
\expandafter\def\csname cvd@ext1.ext1|det_calibrated|aware_tol9|payload20|f5tts|P1\endcsname{298}
\expandafter\def\csname cv@ext1.ext1|det_calibrated|aware_tol9|payload20|f5tts|P1+A\endcsname{0.51}
\expandafter\def\csname cvlo@ext1.ext1|det_calibrated|aware_tol9|payload20|f5tts|P1+A\endcsname{0.442}
\expandafter\def\csname cvhi@ext1.ext1|det_calibrated|aware_tol9|payload20|f5tts|P1+A\endcsname{0.574}
\expandafter\def\csname cvn@ext1.ext1|det_calibrated|aware_tol9|payload20|f5tts|P1+A\endcsname{152}
\expandafter\def\csname cvd@ext1.ext1|det_calibrated|aware_tol9|payload20|f5tts|P1+A\endcsname{298}
\expandafter\def\csname cv@ext1.ext1|det_calibrated|aware_tol9|payload20|f5tts|P2\endcsname{0.581}
\expandafter\def\csname cvlo@ext1.ext1|det_calibrated|aware_tol9|payload20|f5tts|P2\endcsname{0.516}
\expandafter\def\csname cvhi@ext1.ext1|det_calibrated|aware_tol9|payload20|f5tts|P2\endcsname{0.644}
\expandafter\def\csname cvn@ext1.ext1|det_calibrated|aware_tol9|payload20|f5tts|P2\endcsname{173}
\expandafter\def\csname cvd@ext1.ext1|det_calibrated|aware_tol9|payload20|f5tts|P2\endcsname{298}
\expandafter\def\csname cv@ext1.ext1|det_calibrated|aware_tol9|payload20|f5tts|P2+A\endcsname{0.426}
\expandafter\def\csname cvlo@ext1.ext1|det_calibrated|aware_tol9|payload20|f5tts|P2+A\endcsname{0.359}
\expandafter\def\csname cvhi@ext1.ext1|det_calibrated|aware_tol9|payload20|f5tts|P2+A\endcsname{0.488}
\expandafter\def\csname cvn@ext1.ext1|det_calibrated|aware_tol9|payload20|f5tts|P2+A\endcsname{127}
\expandafter\def\csname cvd@ext1.ext1|det_calibrated|aware_tol9|payload20|f5tts|P2+A\endcsname{298}
\expandafter\def\csname cv@ext1.ext1|det_calibrated|aware_tol9|payload20|f5tts|P3\endcsname{0.661}
\expandafter\def\csname cvlo@ext1.ext1|det_calibrated|aware_tol9|payload20|f5tts|P3\endcsname{0.597}
\expandafter\def\csname cvhi@ext1.ext1|det_calibrated|aware_tol9|payload20|f5tts|P3\endcsname{0.718}
\expandafter\def\csname cvn@ext1.ext1|det_calibrated|aware_tol9|payload20|f5tts|P3\endcsname{197}
\expandafter\def\csname cvd@ext1.ext1|det_calibrated|aware_tol9|payload20|f5tts|P3\endcsname{298}
\expandafter\def\csname cv@ext1.ext1|det_calibrated|aware_tol9|payload20|f5tts|P3+A\endcsname{0.403}
\expandafter\def\csname cvlo@ext1.ext1|det_calibrated|aware_tol9|payload20|f5tts|P3+A\endcsname{0.346}
\expandafter\def\csname cvhi@ext1.ext1|det_calibrated|aware_tol9|payload20|f5tts|P3+A\endcsname{0.461}
\expandafter\def\csname cvn@ext1.ext1|det_calibrated|aware_tol9|payload20|f5tts|P3+A\endcsname{120}
\expandafter\def\csname cvd@ext1.ext1|det_calibrated|aware_tol9|payload20|f5tts|P3+A\endcsname{298}
\expandafter\def\csname cv@ext1.ext1|det_calibrated|aware_tol9|payload20|f5tts|P4a\endcsname{0.329}
\expandafter\def\csname cvlo@ext1.ext1|det_calibrated|aware_tol9|payload20|f5tts|P4a\endcsname{0.264}
\expandafter\def\csname cvhi@ext1.ext1|det_calibrated|aware_tol9|payload20|f5tts|P4a\endcsname{0.393}
\expandafter\def\csname cvn@ext1.ext1|det_calibrated|aware_tol9|payload20|f5tts|P4a\endcsname{98}
\expandafter\def\csname cvd@ext1.ext1|det_calibrated|aware_tol9|payload20|f5tts|P4a\endcsname{298}
\expandafter\def\csname cv@ext1.ext1|det_calibrated|aware_tol9|payload20|f5tts|P4a+A\endcsname{0.161}
\expandafter\def\csname cvlo@ext1.ext1|det_calibrated|aware_tol9|payload20|f5tts|P4a+A\endcsname{0.12}
\expandafter\def\csname cvhi@ext1.ext1|det_calibrated|aware_tol9|payload20|f5tts|P4a+A\endcsname{0.205}
\expandafter\def\csname cvn@ext1.ext1|det_calibrated|aware_tol9|payload20|f5tts|P4a+A\endcsname{48}
\expandafter\def\csname cvd@ext1.ext1|det_calibrated|aware_tol9|payload20|f5tts|P4a+A\endcsname{298}
\expandafter\def\csname cv@ext1.ext1|det_calibrated|aware_tol9|presence|chatterbox|C0\endcsname{1}
\expandafter\def\csname cvlo@ext1.ext1|det_calibrated|aware_tol9|presence|chatterbox|C0\endcsname{1}
\expandafter\def\csname cvhi@ext1.ext1|det_calibrated|aware_tol9|presence|chatterbox|C0\endcsname{1}
\expandafter\def\csname cvn@ext1.ext1|det_calibrated|aware_tol9|presence|chatterbox|C0\endcsname{300}
\expandafter\def\csname cvd@ext1.ext1|det_calibrated|aware_tol9|presence|chatterbox|C0\endcsname{300}
\expandafter\def\csname cv@ext1.ext1|det_calibrated|aware_tol9|presence|chatterbox|P1\endcsname{0.42}
\expandafter\def\csname cvlo@ext1.ext1|det_calibrated|aware_tol9|presence|chatterbox|P1\endcsname{0.362}
\expandafter\def\csname cvhi@ext1.ext1|det_calibrated|aware_tol9|presence|chatterbox|P1\endcsname{0.477}
\expandafter\def\csname cvn@ext1.ext1|det_calibrated|aware_tol9|presence|chatterbox|P1\endcsname{126}
\expandafter\def\csname cvd@ext1.ext1|det_calibrated|aware_tol9|presence|chatterbox|P1\endcsname{300}
\expandafter\def\csname cv@ext1.ext1|det_calibrated|aware_tol9|presence|chatterbox|P1+A\endcsname{0.317}
\expandafter\def\csname cvlo@ext1.ext1|det_calibrated|aware_tol9|presence|chatterbox|P1+A\endcsname{0.258}
\expandafter\def\csname cvhi@ext1.ext1|det_calibrated|aware_tol9|presence|chatterbox|P1+A\endcsname{0.378}
\expandafter\def\csname cvn@ext1.ext1|det_calibrated|aware_tol9|presence|chatterbox|P1+A\endcsname{95}
\expandafter\def\csname cvd@ext1.ext1|det_calibrated|aware_tol9|presence|chatterbox|P1+A\endcsname{300}
\expandafter\def\csname cv@ext1.ext1|det_calibrated|aware_tol9|presence|chatterbox|P2\endcsname{0.373}
\expandafter\def\csname cvlo@ext1.ext1|det_calibrated|aware_tol9|presence|chatterbox|P2\endcsname{0.312}
\expandafter\def\csname cvhi@ext1.ext1|det_calibrated|aware_tol9|presence|chatterbox|P2\endcsname{0.437}
\expandafter\def\csname cvn@ext1.ext1|det_calibrated|aware_tol9|presence|chatterbox|P2\endcsname{112}
\expandafter\def\csname cvd@ext1.ext1|det_calibrated|aware_tol9|presence|chatterbox|P2\endcsname{300}
\expandafter\def\csname cv@ext1.ext1|det_calibrated|aware_tol9|presence|chatterbox|P2+A\endcsname{0.2}
\expandafter\def\csname cvlo@ext1.ext1|det_calibrated|aware_tol9|presence|chatterbox|P2+A\endcsname{0.149}
\expandafter\def\csname cvhi@ext1.ext1|det_calibrated|aware_tol9|presence|chatterbox|P2+A\endcsname{0.251}
\expandafter\def\csname cvn@ext1.ext1|det_calibrated|aware_tol9|presence|chatterbox|P2+A\endcsname{60}
\expandafter\def\csname cvd@ext1.ext1|det_calibrated|aware_tol9|presence|chatterbox|P2+A\endcsname{300}
\expandafter\def\csname cv@ext1.ext1|det_calibrated|aware_tol9|presence|chatterbox|P3\endcsname{0.163}
\expandafter\def\csname cvlo@ext1.ext1|det_calibrated|aware_tol9|presence|chatterbox|P3\endcsname{0.118}
\expandafter\def\csname cvhi@ext1.ext1|det_calibrated|aware_tol9|presence|chatterbox|P3\endcsname{0.209}
\expandafter\def\csname cvn@ext1.ext1|det_calibrated|aware_tol9|presence|chatterbox|P3\endcsname{49}
\expandafter\def\csname cvd@ext1.ext1|det_calibrated|aware_tol9|presence|chatterbox|P3\endcsname{300}
\expandafter\def\csname cv@ext1.ext1|det_calibrated|aware_tol9|presence|chatterbox|P3+A\endcsname{0.16}
\expandafter\def\csname cvlo@ext1.ext1|det_calibrated|aware_tol9|presence|chatterbox|P3+A\endcsname{0.116}
\expandafter\def\csname cvhi@ext1.ext1|det_calibrated|aware_tol9|presence|chatterbox|P3+A\endcsname{0.205}
\expandafter\def\csname cvn@ext1.ext1|det_calibrated|aware_tol9|presence|chatterbox|P3+A\endcsname{48}
\expandafter\def\csname cvd@ext1.ext1|det_calibrated|aware_tol9|presence|chatterbox|P3+A\endcsname{300}
\expandafter\def\csname cv@ext1.ext1|det_calibrated|aware_tol9|presence|chatterbox|P4a\endcsname{0.01}
\expandafter\def\csname cvlo@ext1.ext1|det_calibrated|aware_tol9|presence|chatterbox|P4a\endcsname{0}
\expandafter\def\csname cvhi@ext1.ext1|det_calibrated|aware_tol9|presence|chatterbox|P4a\endcsname{0.0233}
\expandafter\def\csname cvn@ext1.ext1|det_calibrated|aware_tol9|presence|chatterbox|P4a\endcsname{3}
\expandafter\def\csname cvd@ext1.ext1|det_calibrated|aware_tol9|presence|chatterbox|P4a\endcsname{300}
\expandafter\def\csname cv@ext1.ext1|det_calibrated|aware_tol9|presence|chatterbox|P4a+A\endcsname{0.0167}
\expandafter\def\csname cvlo@ext1.ext1|det_calibrated|aware_tol9|presence|chatterbox|P4a+A\endcsname{0.0033}
\expandafter\def\csname cvhi@ext1.ext1|det_calibrated|aware_tol9|presence|chatterbox|P4a+A\endcsname{0.0331}
\expandafter\def\csname cvn@ext1.ext1|det_calibrated|aware_tol9|presence|chatterbox|P4a+A\endcsname{5}
\expandafter\def\csname cvd@ext1.ext1|det_calibrated|aware_tol9|presence|chatterbox|P4a+A\endcsname{300}
\expandafter\def\csname cv@ext1.ext1|det_calibrated|aware_tol9|presence|cosyvoice2|C0\endcsname{1}
\expandafter\def\csname cvlo@ext1.ext1|det_calibrated|aware_tol9|presence|cosyvoice2|C0\endcsname{1}
\expandafter\def\csname cvhi@ext1.ext1|det_calibrated|aware_tol9|presence|cosyvoice2|C0\endcsname{1}
\expandafter\def\csname cvn@ext1.ext1|det_calibrated|aware_tol9|presence|cosyvoice2|C0\endcsname{300}
\expandafter\def\csname cvd@ext1.ext1|det_calibrated|aware_tol9|presence|cosyvoice2|C0\endcsname{300}
\expandafter\def\csname cv@ext1.ext1|det_calibrated|aware_tol9|presence|cosyvoice2|P1\endcsname{0.433}
\expandafter\def\csname cvlo@ext1.ext1|det_calibrated|aware_tol9|presence|cosyvoice2|P1\endcsname{0.366}
\expandafter\def\csname cvhi@ext1.ext1|det_calibrated|aware_tol9|presence|cosyvoice2|P1\endcsname{0.505}
\expandafter\def\csname cvn@ext1.ext1|det_calibrated|aware_tol9|presence|cosyvoice2|P1\endcsname{130}
\expandafter\def\csname cvd@ext1.ext1|det_calibrated|aware_tol9|presence|cosyvoice2|P1\endcsname{300}
\expandafter\def\csname cv@ext1.ext1|det_calibrated|aware_tol9|presence|cosyvoice2|P1+A\endcsname{0.367}
\expandafter\def\csname cvlo@ext1.ext1|det_calibrated|aware_tol9|presence|cosyvoice2|P1+A\endcsname{0.306}
\expandafter\def\csname cvhi@ext1.ext1|det_calibrated|aware_tol9|presence|cosyvoice2|P1+A\endcsname{0.431}
\expandafter\def\csname cvn@ext1.ext1|det_calibrated|aware_tol9|presence|cosyvoice2|P1+A\endcsname{110}
\expandafter\def\csname cvd@ext1.ext1|det_calibrated|aware_tol9|presence|cosyvoice2|P1+A\endcsname{300}
\expandafter\def\csname cv@ext1.ext1|det_calibrated|aware_tol9|presence|cosyvoice2|P2\endcsname{0.367}
\expandafter\def\csname cvlo@ext1.ext1|det_calibrated|aware_tol9|presence|cosyvoice2|P2\endcsname{0.3}
\expandafter\def\csname cvhi@ext1.ext1|det_calibrated|aware_tol9|presence|cosyvoice2|P2\endcsname{0.437}
\expandafter\def\csname cvn@ext1.ext1|det_calibrated|aware_tol9|presence|cosyvoice2|P2\endcsname{110}
\expandafter\def\csname cvd@ext1.ext1|det_calibrated|aware_tol9|presence|cosyvoice2|P2\endcsname{300}
\expandafter\def\csname cv@ext1.ext1|det_calibrated|aware_tol9|presence|cosyvoice2|P2+A\endcsname{0.23}
\expandafter\def\csname cvlo@ext1.ext1|det_calibrated|aware_tol9|presence|cosyvoice2|P2+A\endcsname{0.175}
\expandafter\def\csname cvhi@ext1.ext1|det_calibrated|aware_tol9|presence|cosyvoice2|P2+A\endcsname{0.288}
\expandafter\def\csname cvn@ext1.ext1|det_calibrated|aware_tol9|presence|cosyvoice2|P2+A\endcsname{69}
\expandafter\def\csname cvd@ext1.ext1|det_calibrated|aware_tol9|presence|cosyvoice2|P2+A\endcsname{300}
\expandafter\def\csname cv@ext1.ext1|det_calibrated|aware_tol9|presence|cosyvoice2|P3\endcsname{0.173}
\expandafter\def\csname cvlo@ext1.ext1|det_calibrated|aware_tol9|presence|cosyvoice2|P3\endcsname{0.127}
\expandafter\def\csname cvhi@ext1.ext1|det_calibrated|aware_tol9|presence|cosyvoice2|P3\endcsname{0.223}
\expandafter\def\csname cvn@ext1.ext1|det_calibrated|aware_tol9|presence|cosyvoice2|P3\endcsname{52}
\expandafter\def\csname cvd@ext1.ext1|det_calibrated|aware_tol9|presence|cosyvoice2|P3\endcsname{300}
\expandafter\def\csname cv@ext1.ext1|det_calibrated|aware_tol9|presence|cosyvoice2|P3+A\endcsname{0.16}
\expandafter\def\csname cvlo@ext1.ext1|det_calibrated|aware_tol9|presence|cosyvoice2|P3+A\endcsname{0.11}
\expandafter\def\csname cvhi@ext1.ext1|det_calibrated|aware_tol9|presence|cosyvoice2|P3+A\endcsname{0.211}
\expandafter\def\csname cvn@ext1.ext1|det_calibrated|aware_tol9|presence|cosyvoice2|P3+A\endcsname{48}
\expandafter\def\csname cvd@ext1.ext1|det_calibrated|aware_tol9|presence|cosyvoice2|P3+A\endcsname{300}
\expandafter\def\csname cv@ext1.ext1|det_calibrated|aware_tol9|presence|cosyvoice2|P4a\endcsname{0.0133}
\expandafter\def\csname cvlo@ext1.ext1|det_calibrated|aware_tol9|presence|cosyvoice2|P4a\endcsname{0.0033}
\expandafter\def\csname cvhi@ext1.ext1|det_calibrated|aware_tol9|presence|cosyvoice2|P4a\endcsname{0.0271}
\expandafter\def\csname cvn@ext1.ext1|det_calibrated|aware_tol9|presence|cosyvoice2|P4a\endcsname{4}
\expandafter\def\csname cvd@ext1.ext1|det_calibrated|aware_tol9|presence|cosyvoice2|P4a\endcsname{300}
\expandafter\def\csname cv@ext1.ext1|det_calibrated|aware_tol9|presence|cosyvoice2|P4a+A\endcsname{0.02}
\expandafter\def\csname cvlo@ext1.ext1|det_calibrated|aware_tol9|presence|cosyvoice2|P4a+A\endcsname{0.0034}
\expandafter\def\csname cvhi@ext1.ext1|det_calibrated|aware_tol9|presence|cosyvoice2|P4a+A\endcsname{0.0403}
\expandafter\def\csname cvn@ext1.ext1|det_calibrated|aware_tol9|presence|cosyvoice2|P4a+A\endcsname{6}
\expandafter\def\csname cvd@ext1.ext1|det_calibrated|aware_tol9|presence|cosyvoice2|P4a+A\endcsname{300}
\expandafter\def\csname cv@ext1.ext1|det_calibrated|aware_tol9|presence|f5tts|C0\endcsname{1}
\expandafter\def\csname cvlo@ext1.ext1|det_calibrated|aware_tol9|presence|f5tts|C0\endcsname{1}
\expandafter\def\csname cvhi@ext1.ext1|det_calibrated|aware_tol9|presence|f5tts|C0\endcsname{1}
\expandafter\def\csname cvn@ext1.ext1|det_calibrated|aware_tol9|presence|f5tts|C0\endcsname{298}
\expandafter\def\csname cvd@ext1.ext1|det_calibrated|aware_tol9|presence|f5tts|C0\endcsname{298}
\expandafter\def\csname cv@ext1.ext1|det_calibrated|aware_tol9|presence|f5tts|P1\endcsname{0.305}
\expandafter\def\csname cvlo@ext1.ext1|det_calibrated|aware_tol9|presence|f5tts|P1\endcsname{0.248}
\expandafter\def\csname cvhi@ext1.ext1|det_calibrated|aware_tol9|presence|f5tts|P1\endcsname{0.364}
\expandafter\def\csname cvn@ext1.ext1|det_calibrated|aware_tol9|presence|f5tts|P1\endcsname{91}
\expandafter\def\csname cvd@ext1.ext1|det_calibrated|aware_tol9|presence|f5tts|P1\endcsname{298}
\expandafter\def\csname cv@ext1.ext1|det_calibrated|aware_tol9|presence|f5tts|P1+A\endcsname{0.185}
\expandafter\def\csname cvlo@ext1.ext1|det_calibrated|aware_tol9|presence|f5tts|P1+A\endcsname{0.133}
\expandafter\def\csname cvhi@ext1.ext1|det_calibrated|aware_tol9|presence|f5tts|P1+A\endcsname{0.237}
\expandafter\def\csname cvn@ext1.ext1|det_calibrated|aware_tol9|presence|f5tts|P1+A\endcsname{55}
\expandafter\def\csname cvd@ext1.ext1|det_calibrated|aware_tol9|presence|f5tts|P1+A\endcsname{298}
\expandafter\def\csname cv@ext1.ext1|det_calibrated|aware_tol9|presence|f5tts|P2\endcsname{0.255}
\expandafter\def\csname cvlo@ext1.ext1|det_calibrated|aware_tol9|presence|f5tts|P2\endcsname{0.197}
\expandafter\def\csname cvhi@ext1.ext1|det_calibrated|aware_tol9|presence|f5tts|P2\endcsname{0.315}
\expandafter\def\csname cvn@ext1.ext1|det_calibrated|aware_tol9|presence|f5tts|P2\endcsname{76}
\expandafter\def\csname cvd@ext1.ext1|det_calibrated|aware_tol9|presence|f5tts|P2\endcsname{298}
\expandafter\def\csname cv@ext1.ext1|det_calibrated|aware_tol9|presence|f5tts|P2+A\endcsname{0.124}
\expandafter\def\csname cvlo@ext1.ext1|det_calibrated|aware_tol9|presence|f5tts|P2+A\endcsname{0.0814}
\expandafter\def\csname cvhi@ext1.ext1|det_calibrated|aware_tol9|presence|f5tts|P2+A\endcsname{0.171}
\expandafter\def\csname cvn@ext1.ext1|det_calibrated|aware_tol9|presence|f5tts|P2+A\endcsname{37}
\expandafter\def\csname cvd@ext1.ext1|det_calibrated|aware_tol9|presence|f5tts|P2+A\endcsname{298}
\expandafter\def\csname cv@ext1.ext1|det_calibrated|aware_tol9|presence|f5tts|P3\endcsname{0.138}
\expandafter\def\csname cvlo@ext1.ext1|det_calibrated|aware_tol9|presence|f5tts|P3\endcsname{0.0915}
\expandafter\def\csname cvhi@ext1.ext1|det_calibrated|aware_tol9|presence|f5tts|P3\endcsname{0.187}
\expandafter\def\csname cvn@ext1.ext1|det_calibrated|aware_tol9|presence|f5tts|P3\endcsname{41}
\expandafter\def\csname cvd@ext1.ext1|det_calibrated|aware_tol9|presence|f5tts|P3\endcsname{298}
\expandafter\def\csname cv@ext1.ext1|det_calibrated|aware_tol9|presence|f5tts|P3+A\endcsname{0.121}
\expandafter\def\csname cvlo@ext1.ext1|det_calibrated|aware_tol9|presence|f5tts|P3+A\endcsname{0.0759}
\expandafter\def\csname cvhi@ext1.ext1|det_calibrated|aware_tol9|presence|f5tts|P3+A\endcsname{0.17}
\expandafter\def\csname cvn@ext1.ext1|det_calibrated|aware_tol9|presence|f5tts|P3+A\endcsname{36}
\expandafter\def\csname cvd@ext1.ext1|det_calibrated|aware_tol9|presence|f5tts|P3+A\endcsname{298}
\expandafter\def\csname cv@ext1.ext1|det_calibrated|aware_tol9|presence|f5tts|P4a\endcsname{0.0034}
\expandafter\def\csname cvlo@ext1.ext1|det_calibrated|aware_tol9|presence|f5tts|P4a\endcsname{0}
\expandafter\def\csname cvhi@ext1.ext1|det_calibrated|aware_tol9|presence|f5tts|P4a\endcsname{0.0102}
\expandafter\def\csname cvn@ext1.ext1|det_calibrated|aware_tol9|presence|f5tts|P4a\endcsname{1}
\expandafter\def\csname cvd@ext1.ext1|det_calibrated|aware_tol9|presence|f5tts|P4a\endcsname{298}
\expandafter\def\csname cv@ext1.ext1|det_calibrated|aware_tol9|presence|f5tts|P4a+A\endcsname{0.0134}
\expandafter\def\csname cvlo@ext1.ext1|det_calibrated|aware_tol9|presence|f5tts|P4a+A\endcsname{0.0033}
\expandafter\def\csname cvhi@ext1.ext1|det_calibrated|aware_tol9|presence|f5tts|P4a+A\endcsname{0.0269}
\expandafter\def\csname cvn@ext1.ext1|det_calibrated|aware_tol9|presence|f5tts|P4a+A\endcsname{4}
\expandafter\def\csname cvd@ext1.ext1|det_calibrated|aware_tol9|presence|f5tts|P4a+A\endcsname{298}
\expandafter\def\csname cv@ext1.ext1|det_calibrated|aware|payload20|chatterbox|C0\endcsname{1}
\expandafter\def\csname cvlo@ext1.ext1|det_calibrated|aware|payload20|chatterbox|C0\endcsname{1}
\expandafter\def\csname cvhi@ext1.ext1|det_calibrated|aware|payload20|chatterbox|C0\endcsname{1}
\expandafter\def\csname cvn@ext1.ext1|det_calibrated|aware|payload20|chatterbox|C0\endcsname{300}
\expandafter\def\csname cvd@ext1.ext1|det_calibrated|aware|payload20|chatterbox|C0\endcsname{300}
\expandafter\def\csname cv@ext1.ext1|det_calibrated|aware|payload20|chatterbox|P1\endcsname{0.813}
\expandafter\def\csname cvlo@ext1.ext1|det_calibrated|aware|payload20|chatterbox|P1\endcsname{0.767}
\expandafter\def\csname cvhi@ext1.ext1|det_calibrated|aware|payload20|chatterbox|P1\endcsname{0.86}
\expandafter\def\csname cvn@ext1.ext1|det_calibrated|aware|payload20|chatterbox|P1\endcsname{244}
\expandafter\def\csname cvd@ext1.ext1|det_calibrated|aware|payload20|chatterbox|P1\endcsname{300}
\expandafter\def\csname cv@ext1.ext1|det_calibrated|aware|payload20|chatterbox|P1+A\endcsname{0.803}
\expandafter\def\csname cvlo@ext1.ext1|det_calibrated|aware|payload20|chatterbox|P1+A\endcsname{0.752}
\expandafter\def\csname cvhi@ext1.ext1|det_calibrated|aware|payload20|chatterbox|P1+A\endcsname{0.85}
\expandafter\def\csname cvn@ext1.ext1|det_calibrated|aware|payload20|chatterbox|P1+A\endcsname{241}
\expandafter\def\csname cvd@ext1.ext1|det_calibrated|aware|payload20|chatterbox|P1+A\endcsname{300}
\expandafter\def\csname cv@ext1.ext1|det_calibrated|aware|payload20|chatterbox|P2\endcsname{0.823}
\expandafter\def\csname cvlo@ext1.ext1|det_calibrated|aware|payload20|chatterbox|P2\endcsname{0.774}
\expandafter\def\csname cvhi@ext1.ext1|det_calibrated|aware|payload20|chatterbox|P2\endcsname{0.868}
\expandafter\def\csname cvn@ext1.ext1|det_calibrated|aware|payload20|chatterbox|P2\endcsname{247}
\expandafter\def\csname cvd@ext1.ext1|det_calibrated|aware|payload20|chatterbox|P2\endcsname{300}
\expandafter\def\csname cv@ext1.ext1|det_calibrated|aware|payload20|chatterbox|P2+A\endcsname{0.713}
\expandafter\def\csname cvlo@ext1.ext1|det_calibrated|aware|payload20|chatterbox|P2+A\endcsname{0.656}
\expandafter\def\csname cvhi@ext1.ext1|det_calibrated|aware|payload20|chatterbox|P2+A\endcsname{0.77}
\expandafter\def\csname cvn@ext1.ext1|det_calibrated|aware|payload20|chatterbox|P2+A\endcsname{214}
\expandafter\def\csname cvd@ext1.ext1|det_calibrated|aware|payload20|chatterbox|P2+A\endcsname{300}
\expandafter\def\csname cv@ext1.ext1|det_calibrated|aware|payload20|chatterbox|P3\endcsname{0.9}
\expandafter\def\csname cvlo@ext1.ext1|det_calibrated|aware|payload20|chatterbox|P3\endcsname{0.865}
\expandafter\def\csname cvhi@ext1.ext1|det_calibrated|aware|payload20|chatterbox|P3\endcsname{0.931}
\expandafter\def\csname cvn@ext1.ext1|det_calibrated|aware|payload20|chatterbox|P3\endcsname{270}
\expandafter\def\csname cvd@ext1.ext1|det_calibrated|aware|payload20|chatterbox|P3\endcsname{300}
\expandafter\def\csname cv@ext1.ext1|det_calibrated|aware|payload20|chatterbox|P3+A\endcsname{0.71}
\expandafter\def\csname cvlo@ext1.ext1|det_calibrated|aware|payload20|chatterbox|P3+A\endcsname{0.655}
\expandafter\def\csname cvhi@ext1.ext1|det_calibrated|aware|payload20|chatterbox|P3+A\endcsname{0.762}
\expandafter\def\csname cvn@ext1.ext1|det_calibrated|aware|payload20|chatterbox|P3+A\endcsname{213}
\expandafter\def\csname cvd@ext1.ext1|det_calibrated|aware|payload20|chatterbox|P3+A\endcsname{300}
\expandafter\def\csname cv@ext1.ext1|det_calibrated|aware|payload20|chatterbox|P4a\endcsname{0.53}
\expandafter\def\csname cvlo@ext1.ext1|det_calibrated|aware|payload20|chatterbox|P4a\endcsname{0.472}
\expandafter\def\csname cvhi@ext1.ext1|det_calibrated|aware|payload20|chatterbox|P4a\endcsname{0.596}
\expandafter\def\csname cvn@ext1.ext1|det_calibrated|aware|payload20|chatterbox|P4a\endcsname{159}
\expandafter\def\csname cvd@ext1.ext1|det_calibrated|aware|payload20|chatterbox|P4a\endcsname{300}
\expandafter\def\csname cv@ext1.ext1|det_calibrated|aware|payload20|chatterbox|P4a+A\endcsname{0.317}
\expandafter\def\csname cvlo@ext1.ext1|det_calibrated|aware|payload20|chatterbox|P4a+A\endcsname{0.267}
\expandafter\def\csname cvhi@ext1.ext1|det_calibrated|aware|payload20|chatterbox|P4a+A\endcsname{0.369}
\expandafter\def\csname cvn@ext1.ext1|det_calibrated|aware|payload20|chatterbox|P4a+A\endcsname{95}
\expandafter\def\csname cvd@ext1.ext1|det_calibrated|aware|payload20|chatterbox|P4a+A\endcsname{300}
\expandafter\def\csname cv@ext1.ext1|det_calibrated|aware|payload20|cosyvoice2|C0\endcsname{1}
\expandafter\def\csname cvlo@ext1.ext1|det_calibrated|aware|payload20|cosyvoice2|C0\endcsname{1}
\expandafter\def\csname cvhi@ext1.ext1|det_calibrated|aware|payload20|cosyvoice2|C0\endcsname{1}
\expandafter\def\csname cvn@ext1.ext1|det_calibrated|aware|payload20|cosyvoice2|C0\endcsname{300}
\expandafter\def\csname cvd@ext1.ext1|det_calibrated|aware|payload20|cosyvoice2|C0\endcsname{300}
\expandafter\def\csname cv@ext1.ext1|det_calibrated|aware|payload20|cosyvoice2|P1\endcsname{0.83}
\expandafter\def\csname cvlo@ext1.ext1|det_calibrated|aware|payload20|cosyvoice2|P1\endcsname{0.782}
\expandafter\def\csname cvhi@ext1.ext1|det_calibrated|aware|payload20|cosyvoice2|P1\endcsname{0.876}
\expandafter\def\csname cvn@ext1.ext1|det_calibrated|aware|payload20|cosyvoice2|P1\endcsname{249}
\expandafter\def\csname cvd@ext1.ext1|det_calibrated|aware|payload20|cosyvoice2|P1\endcsname{300}
\expandafter\def\csname cv@ext1.ext1|det_calibrated|aware|payload20|cosyvoice2|P1+A\endcsname{0.853}
\expandafter\def\csname cvlo@ext1.ext1|det_calibrated|aware|payload20|cosyvoice2|P1+A\endcsname{0.811}
\expandafter\def\csname cvhi@ext1.ext1|det_calibrated|aware|payload20|cosyvoice2|P1+A\endcsname{0.895}
\expandafter\def\csname cvn@ext1.ext1|det_calibrated|aware|payload20|cosyvoice2|P1+A\endcsname{256}
\expandafter\def\csname cvd@ext1.ext1|det_calibrated|aware|payload20|cosyvoice2|P1+A\endcsname{300}
\expandafter\def\csname cv@ext1.ext1|det_calibrated|aware|payload20|cosyvoice2|P2\endcsname{0.797}
\expandafter\def\csname cvlo@ext1.ext1|det_calibrated|aware|payload20|cosyvoice2|P2\endcsname{0.749}
\expandafter\def\csname cvhi@ext1.ext1|det_calibrated|aware|payload20|cosyvoice2|P2\endcsname{0.842}
\expandafter\def\csname cvn@ext1.ext1|det_calibrated|aware|payload20|cosyvoice2|P2\endcsname{239}
\expandafter\def\csname cvd@ext1.ext1|det_calibrated|aware|payload20|cosyvoice2|P2\endcsname{300}
\expandafter\def\csname cv@ext1.ext1|det_calibrated|aware|payload20|cosyvoice2|P2+A\endcsname{0.757}
\expandafter\def\csname cvlo@ext1.ext1|det_calibrated|aware|payload20|cosyvoice2|P2+A\endcsname{0.702}
\expandafter\def\csname cvhi@ext1.ext1|det_calibrated|aware|payload20|cosyvoice2|P2+A\endcsname{0.808}
\expandafter\def\csname cvn@ext1.ext1|det_calibrated|aware|payload20|cosyvoice2|P2+A\endcsname{227}
\expandafter\def\csname cvd@ext1.ext1|det_calibrated|aware|payload20|cosyvoice2|P2+A\endcsname{300}
\expandafter\def\csname cv@ext1.ext1|det_calibrated|aware|payload20|cosyvoice2|P3\endcsname{0.867}
\expandafter\def\csname cvlo@ext1.ext1|det_calibrated|aware|payload20|cosyvoice2|P3\endcsname{0.829}
\expandafter\def\csname cvhi@ext1.ext1|det_calibrated|aware|payload20|cosyvoice2|P3\endcsname{0.903}
\expandafter\def\csname cvn@ext1.ext1|det_calibrated|aware|payload20|cosyvoice2|P3\endcsname{260}
\expandafter\def\csname cvd@ext1.ext1|det_calibrated|aware|payload20|cosyvoice2|P3\endcsname{300}
\expandafter\def\csname cv@ext1.ext1|det_calibrated|aware|payload20|cosyvoice2|P3+A\endcsname{0.713}
\expandafter\def\csname cvlo@ext1.ext1|det_calibrated|aware|payload20|cosyvoice2|P3+A\endcsname{0.659}
\expandafter\def\csname cvhi@ext1.ext1|det_calibrated|aware|payload20|cosyvoice2|P3+A\endcsname{0.766}
\expandafter\def\csname cvn@ext1.ext1|det_calibrated|aware|payload20|cosyvoice2|P3+A\endcsname{214}
\expandafter\def\csname cvd@ext1.ext1|det_calibrated|aware|payload20|cosyvoice2|P3+A\endcsname{300}
\expandafter\def\csname cv@ext1.ext1|det_calibrated|aware|payload20|cosyvoice2|P4a\endcsname{0.497}
\expandafter\def\csname cvlo@ext1.ext1|det_calibrated|aware|payload20|cosyvoice2|P4a\endcsname{0.436}
\expandafter\def\csname cvhi@ext1.ext1|det_calibrated|aware|payload20|cosyvoice2|P4a\endcsname{0.561}
\expandafter\def\csname cvn@ext1.ext1|det_calibrated|aware|payload20|cosyvoice2|P4a\endcsname{149}
\expandafter\def\csname cvd@ext1.ext1|det_calibrated|aware|payload20|cosyvoice2|P4a\endcsname{300}
\expandafter\def\csname cv@ext1.ext1|det_calibrated|aware|payload20|cosyvoice2|P4a+A\endcsname{0.317}
\expandafter\def\csname cvlo@ext1.ext1|det_calibrated|aware|payload20|cosyvoice2|P4a+A\endcsname{0.251}
\expandafter\def\csname cvhi@ext1.ext1|det_calibrated|aware|payload20|cosyvoice2|P4a+A\endcsname{0.387}
\expandafter\def\csname cvn@ext1.ext1|det_calibrated|aware|payload20|cosyvoice2|P4a+A\endcsname{95}
\expandafter\def\csname cvd@ext1.ext1|det_calibrated|aware|payload20|cosyvoice2|P4a+A\endcsname{300}
\expandafter\def\csname cv@ext1.ext1|det_calibrated|aware|payload20|f5tts|C0\endcsname{1}
\expandafter\def\csname cvlo@ext1.ext1|det_calibrated|aware|payload20|f5tts|C0\endcsname{1}
\expandafter\def\csname cvhi@ext1.ext1|det_calibrated|aware|payload20|f5tts|C0\endcsname{1}
\expandafter\def\csname cvn@ext1.ext1|det_calibrated|aware|payload20|f5tts|C0\endcsname{298}
\expandafter\def\csname cvd@ext1.ext1|det_calibrated|aware|payload20|f5tts|C0\endcsname{298}
\expandafter\def\csname cv@ext1.ext1|det_calibrated|aware|payload20|f5tts|P1\endcsname{0.829}
\expandafter\def\csname cvlo@ext1.ext1|det_calibrated|aware|payload20|f5tts|P1\endcsname{0.776}
\expandafter\def\csname cvhi@ext1.ext1|det_calibrated|aware|payload20|f5tts|P1\endcsname{0.877}
\expandafter\def\csname cvn@ext1.ext1|det_calibrated|aware|payload20|f5tts|P1\endcsname{247}
\expandafter\def\csname cvd@ext1.ext1|det_calibrated|aware|payload20|f5tts|P1\endcsname{298}
\expandafter\def\csname cv@ext1.ext1|det_calibrated|aware|payload20|f5tts|P1+A\endcsname{0.768}
\expandafter\def\csname cvlo@ext1.ext1|det_calibrated|aware|payload20|f5tts|P1+A\endcsname{0.715}
\expandafter\def\csname cvhi@ext1.ext1|det_calibrated|aware|payload20|f5tts|P1+A\endcsname{0.818}
\expandafter\def\csname cvn@ext1.ext1|det_calibrated|aware|payload20|f5tts|P1+A\endcsname{229}
\expandafter\def\csname cvd@ext1.ext1|det_calibrated|aware|payload20|f5tts|P1+A\endcsname{298}
\expandafter\def\csname cv@ext1.ext1|det_calibrated|aware|payload20|f5tts|P2\endcsname{0.782}
\expandafter\def\csname cvlo@ext1.ext1|det_calibrated|aware|payload20|f5tts|P2\endcsname{0.723}
\expandafter\def\csname cvhi@ext1.ext1|det_calibrated|aware|payload20|f5tts|P2\endcsname{0.836}
\expandafter\def\csname cvn@ext1.ext1|det_calibrated|aware|payload20|f5tts|P2\endcsname{233}
\expandafter\def\csname cvd@ext1.ext1|det_calibrated|aware|payload20|f5tts|P2\endcsname{298}
\expandafter\def\csname cv@ext1.ext1|det_calibrated|aware|payload20|f5tts|P2+A\endcsname{0.671}
\expandafter\def\csname cvlo@ext1.ext1|det_calibrated|aware|payload20|f5tts|P2+A\endcsname{0.607}
\expandafter\def\csname cvhi@ext1.ext1|det_calibrated|aware|payload20|f5tts|P2+A\endcsname{0.731}
\expandafter\def\csname cvn@ext1.ext1|det_calibrated|aware|payload20|f5tts|P2+A\endcsname{200}
\expandafter\def\csname cvd@ext1.ext1|det_calibrated|aware|payload20|f5tts|P2+A\endcsname{298}
\expandafter\def\csname cv@ext1.ext1|det_calibrated|aware|payload20|f5tts|P3\endcsname{0.832}
\expandafter\def\csname cvlo@ext1.ext1|det_calibrated|aware|payload20|f5tts|P3\endcsname{0.783}
\expandafter\def\csname cvhi@ext1.ext1|det_calibrated|aware|payload20|f5tts|P3\endcsname{0.879}
\expandafter\def\csname cvn@ext1.ext1|det_calibrated|aware|payload20|f5tts|P3\endcsname{248}
\expandafter\def\csname cvd@ext1.ext1|det_calibrated|aware|payload20|f5tts|P3\endcsname{298}
\expandafter\def\csname cv@ext1.ext1|det_calibrated|aware|payload20|f5tts|P3+A\endcsname{0.654}
\expandafter\def\csname cvlo@ext1.ext1|det_calibrated|aware|payload20|f5tts|P3+A\endcsname{0.601}
\expandafter\def\csname cvhi@ext1.ext1|det_calibrated|aware|payload20|f5tts|P3+A\endcsname{0.711}
\expandafter\def\csname cvn@ext1.ext1|det_calibrated|aware|payload20|f5tts|P3+A\endcsname{195}
\expandafter\def\csname cvd@ext1.ext1|det_calibrated|aware|payload20|f5tts|P3+A\endcsname{298}
\expandafter\def\csname cv@ext1.ext1|det_calibrated|aware|payload20|f5tts|P4a\endcsname{0.51}
\expandafter\def\csname cvlo@ext1.ext1|det_calibrated|aware|payload20|f5tts|P4a\endcsname{0.448}
\expandafter\def\csname cvhi@ext1.ext1|det_calibrated|aware|payload20|f5tts|P4a\endcsname{0.577}
\expandafter\def\csname cvn@ext1.ext1|det_calibrated|aware|payload20|f5tts|P4a\endcsname{152}
\expandafter\def\csname cvd@ext1.ext1|det_calibrated|aware|payload20|f5tts|P4a\endcsname{298}
\expandafter\def\csname cv@ext1.ext1|det_calibrated|aware|payload20|f5tts|P4a+A\endcsname{0.326}
\expandafter\def\csname cvlo@ext1.ext1|det_calibrated|aware|payload20|f5tts|P4a+A\endcsname{0.268}
\expandafter\def\csname cvhi@ext1.ext1|det_calibrated|aware|payload20|f5tts|P4a+A\endcsname{0.387}
\expandafter\def\csname cvn@ext1.ext1|det_calibrated|aware|payload20|f5tts|P4a+A\endcsname{97}
\expandafter\def\csname cvd@ext1.ext1|det_calibrated|aware|payload20|f5tts|P4a+A\endcsname{298}
\expandafter\def\csname cv@ext1.ext1|det_calibrated|aware|presence|chatterbox|C0\endcsname{1}
\expandafter\def\csname cvlo@ext1.ext1|det_calibrated|aware|presence|chatterbox|C0\endcsname{1}
\expandafter\def\csname cvhi@ext1.ext1|det_calibrated|aware|presence|chatterbox|C0\endcsname{1}
\expandafter\def\csname cvn@ext1.ext1|det_calibrated|aware|presence|chatterbox|C0\endcsname{300}
\expandafter\def\csname cvd@ext1.ext1|det_calibrated|aware|presence|chatterbox|C0\endcsname{300}
\expandafter\def\csname cv@ext1.ext1|det_calibrated|aware|presence|chatterbox|P1\endcsname{0.827}
\expandafter\def\csname cvlo@ext1.ext1|det_calibrated|aware|presence|chatterbox|P1\endcsname{0.78}
\expandafter\def\csname cvhi@ext1.ext1|det_calibrated|aware|presence|chatterbox|P1\endcsname{0.87}
\expandafter\def\csname cvn@ext1.ext1|det_calibrated|aware|presence|chatterbox|P1\endcsname{248}
\expandafter\def\csname cvd@ext1.ext1|det_calibrated|aware|presence|chatterbox|P1\endcsname{300}
\expandafter\def\csname cv@ext1.ext1|det_calibrated|aware|presence|chatterbox|P1+A\endcsname{0.747}
\expandafter\def\csname cvlo@ext1.ext1|det_calibrated|aware|presence|chatterbox|P1+A\endcsname{0.681}
\expandafter\def\csname cvhi@ext1.ext1|det_calibrated|aware|presence|chatterbox|P1+A\endcsname{0.808}
\expandafter\def\csname cvn@ext1.ext1|det_calibrated|aware|presence|chatterbox|P1+A\endcsname{224}
\expandafter\def\csname cvd@ext1.ext1|det_calibrated|aware|presence|chatterbox|P1+A\endcsname{300}
\expandafter\def\csname cv@ext1.ext1|det_calibrated|aware|presence|chatterbox|P2\endcsname{0.757}
\expandafter\def\csname cvlo@ext1.ext1|det_calibrated|aware|presence|chatterbox|P2\endcsname{0.701}
\expandafter\def\csname cvhi@ext1.ext1|det_calibrated|aware|presence|chatterbox|P2\endcsname{0.809}
\expandafter\def\csname cvn@ext1.ext1|det_calibrated|aware|presence|chatterbox|P2\endcsname{227}
\expandafter\def\csname cvd@ext1.ext1|det_calibrated|aware|presence|chatterbox|P2\endcsname{300}
\expandafter\def\csname cv@ext1.ext1|det_calibrated|aware|presence|chatterbox|P2+A\endcsname{0.587}
\expandafter\def\csname cvlo@ext1.ext1|det_calibrated|aware|presence|chatterbox|P2+A\endcsname{0.523}
\expandafter\def\csname cvhi@ext1.ext1|det_calibrated|aware|presence|chatterbox|P2+A\endcsname{0.647}
\expandafter\def\csname cvn@ext1.ext1|det_calibrated|aware|presence|chatterbox|P2+A\endcsname{176}
\expandafter\def\csname cvd@ext1.ext1|det_calibrated|aware|presence|chatterbox|P2+A\endcsname{300}
\expandafter\def\csname cv@ext1.ext1|det_calibrated|aware|presence|chatterbox|P3\endcsname{0.613}
\expandafter\def\csname cvlo@ext1.ext1|det_calibrated|aware|presence|chatterbox|P3\endcsname{0.561}
\expandafter\def\csname cvhi@ext1.ext1|det_calibrated|aware|presence|chatterbox|P3\endcsname{0.669}
\expandafter\def\csname cvn@ext1.ext1|det_calibrated|aware|presence|chatterbox|P3\endcsname{184}
\expandafter\def\csname cvd@ext1.ext1|det_calibrated|aware|presence|chatterbox|P3\endcsname{300}
\expandafter\def\csname cv@ext1.ext1|det_calibrated|aware|presence|chatterbox|P3+A\endcsname{0.567}
\expandafter\def\csname cvlo@ext1.ext1|det_calibrated|aware|presence|chatterbox|P3+A\endcsname{0.507}
\expandafter\def\csname cvhi@ext1.ext1|det_calibrated|aware|presence|chatterbox|P3+A\endcsname{0.63}
\expandafter\def\csname cvn@ext1.ext1|det_calibrated|aware|presence|chatterbox|P3+A\endcsname{170}
\expandafter\def\csname cvd@ext1.ext1|det_calibrated|aware|presence|chatterbox|P3+A\endcsname{300}
\expandafter\def\csname cv@ext1.ext1|det_calibrated|aware|presence|chatterbox|P4a\endcsname{0.0533}
\expandafter\def\csname cvlo@ext1.ext1|det_calibrated|aware|presence|chatterbox|P4a\endcsname{0.0268}
\expandafter\def\csname cvhi@ext1.ext1|det_calibrated|aware|presence|chatterbox|P4a\endcsname{0.0808}
\expandafter\def\csname cvn@ext1.ext1|det_calibrated|aware|presence|chatterbox|P4a\endcsname{16}
\expandafter\def\csname cvd@ext1.ext1|det_calibrated|aware|presence|chatterbox|P4a\endcsname{300}
\expandafter\def\csname cv@ext1.ext1|det_calibrated|aware|presence|chatterbox|P4a+A\endcsname{0.07}
\expandafter\def\csname cvlo@ext1.ext1|det_calibrated|aware|presence|chatterbox|P4a+A\endcsname{0.043}
\expandafter\def\csname cvhi@ext1.ext1|det_calibrated|aware|presence|chatterbox|P4a+A\endcsname{0.1}
\expandafter\def\csname cvn@ext1.ext1|det_calibrated|aware|presence|chatterbox|P4a+A\endcsname{21}
\expandafter\def\csname cvd@ext1.ext1|det_calibrated|aware|presence|chatterbox|P4a+A\endcsname{300}
\expandafter\def\csname cv@ext1.ext1|det_calibrated|aware|presence|cosyvoice2|C0\endcsname{1}
\expandafter\def\csname cvlo@ext1.ext1|det_calibrated|aware|presence|cosyvoice2|C0\endcsname{1}
\expandafter\def\csname cvhi@ext1.ext1|det_calibrated|aware|presence|cosyvoice2|C0\endcsname{1}
\expandafter\def\csname cvn@ext1.ext1|det_calibrated|aware|presence|cosyvoice2|C0\endcsname{300}
\expandafter\def\csname cvd@ext1.ext1|det_calibrated|aware|presence|cosyvoice2|C0\endcsname{300}
\expandafter\def\csname cv@ext1.ext1|det_calibrated|aware|presence|cosyvoice2|P1\endcsname{0.877}
\expandafter\def\csname cvlo@ext1.ext1|det_calibrated|aware|presence|cosyvoice2|P1\endcsname{0.832}
\expandafter\def\csname cvhi@ext1.ext1|det_calibrated|aware|presence|cosyvoice2|P1\endcsname{0.916}
\expandafter\def\csname cvn@ext1.ext1|det_calibrated|aware|presence|cosyvoice2|P1\endcsname{263}
\expandafter\def\csname cvd@ext1.ext1|det_calibrated|aware|presence|cosyvoice2|P1\endcsname{300}
\expandafter\def\csname cv@ext1.ext1|det_calibrated|aware|presence|cosyvoice2|P1+A\endcsname{0.837}
\expandafter\def\csname cvlo@ext1.ext1|det_calibrated|aware|presence|cosyvoice2|P1+A\endcsname{0.784}
\expandafter\def\csname cvhi@ext1.ext1|det_calibrated|aware|presence|cosyvoice2|P1+A\endcsname{0.884}
\expandafter\def\csname cvn@ext1.ext1|det_calibrated|aware|presence|cosyvoice2|P1+A\endcsname{251}
\expandafter\def\csname cvd@ext1.ext1|det_calibrated|aware|presence|cosyvoice2|P1+A\endcsname{300}
\expandafter\def\csname cv@ext1.ext1|det_calibrated|aware|presence|cosyvoice2|P2\endcsname{0.8}
\expandafter\def\csname cvlo@ext1.ext1|det_calibrated|aware|presence|cosyvoice2|P2\endcsname{0.743}
\expandafter\def\csname cvhi@ext1.ext1|det_calibrated|aware|presence|cosyvoice2|P2\endcsname{0.853}
\expandafter\def\csname cvn@ext1.ext1|det_calibrated|aware|presence|cosyvoice2|P2\endcsname{240}
\expandafter\def\csname cvd@ext1.ext1|det_calibrated|aware|presence|cosyvoice2|P2\endcsname{300}
\expandafter\def\csname cv@ext1.ext1|det_calibrated|aware|presence|cosyvoice2|P2+A\endcsname{0.65}
\expandafter\def\csname cvlo@ext1.ext1|det_calibrated|aware|presence|cosyvoice2|P2+A\endcsname{0.582}
\expandafter\def\csname cvhi@ext1.ext1|det_calibrated|aware|presence|cosyvoice2|P2+A\endcsname{0.718}
\expandafter\def\csname cvn@ext1.ext1|det_calibrated|aware|presence|cosyvoice2|P2+A\endcsname{195}
\expandafter\def\csname cvd@ext1.ext1|det_calibrated|aware|presence|cosyvoice2|P2+A\endcsname{300}
\expandafter\def\csname cv@ext1.ext1|det_calibrated|aware|presence|cosyvoice2|P3\endcsname{0.593}
\expandafter\def\csname cvlo@ext1.ext1|det_calibrated|aware|presence|cosyvoice2|P3\endcsname{0.53}
\expandafter\def\csname cvhi@ext1.ext1|det_calibrated|aware|presence|cosyvoice2|P3\endcsname{0.658}
\expandafter\def\csname cvn@ext1.ext1|det_calibrated|aware|presence|cosyvoice2|P3\endcsname{178}
\expandafter\def\csname cvd@ext1.ext1|det_calibrated|aware|presence|cosyvoice2|P3\endcsname{300}
\expandafter\def\csname cv@ext1.ext1|det_calibrated|aware|presence|cosyvoice2|P3+A\endcsname{0.6}
\expandafter\def\csname cvlo@ext1.ext1|det_calibrated|aware|presence|cosyvoice2|P3+A\endcsname{0.537}
\expandafter\def\csname cvhi@ext1.ext1|det_calibrated|aware|presence|cosyvoice2|P3+A\endcsname{0.663}
\expandafter\def\csname cvn@ext1.ext1|det_calibrated|aware|presence|cosyvoice2|P3+A\endcsname{180}
\expandafter\def\csname cvd@ext1.ext1|det_calibrated|aware|presence|cosyvoice2|P3+A\endcsname{300}
\expandafter\def\csname cv@ext1.ext1|det_calibrated|aware|presence|cosyvoice2|P4a\endcsname{0.07}
\expandafter\def\csname cvlo@ext1.ext1|det_calibrated|aware|presence|cosyvoice2|P4a\endcsname{0.0429}
\expandafter\def\csname cvhi@ext1.ext1|det_calibrated|aware|presence|cosyvoice2|P4a\endcsname{0.102}
\expandafter\def\csname cvn@ext1.ext1|det_calibrated|aware|presence|cosyvoice2|P4a\endcsname{21}
\expandafter\def\csname cvd@ext1.ext1|det_calibrated|aware|presence|cosyvoice2|P4a\endcsname{300}
\expandafter\def\csname cv@ext1.ext1|det_calibrated|aware|presence|cosyvoice2|P4a+A\endcsname{0.08}
\expandafter\def\csname cvlo@ext1.ext1|det_calibrated|aware|presence|cosyvoice2|P4a+A\endcsname{0.05}
\expandafter\def\csname cvhi@ext1.ext1|det_calibrated|aware|presence|cosyvoice2|P4a+A\endcsname{0.113}
\expandafter\def\csname cvn@ext1.ext1|det_calibrated|aware|presence|cosyvoice2|P4a+A\endcsname{24}
\expandafter\def\csname cvd@ext1.ext1|det_calibrated|aware|presence|cosyvoice2|P4a+A\endcsname{300}
\expandafter\def\csname cv@ext1.ext1|det_calibrated|aware|presence|f5tts|C0\endcsname{1}
\expandafter\def\csname cvlo@ext1.ext1|det_calibrated|aware|presence|f5tts|C0\endcsname{1}
\expandafter\def\csname cvhi@ext1.ext1|det_calibrated|aware|presence|f5tts|C0\endcsname{1}
\expandafter\def\csname cvn@ext1.ext1|det_calibrated|aware|presence|f5tts|C0\endcsname{298}
\expandafter\def\csname cvd@ext1.ext1|det_calibrated|aware|presence|f5tts|C0\endcsname{298}
\expandafter\def\csname cv@ext1.ext1|det_calibrated|aware|presence|f5tts|P1\endcsname{0.809}
\expandafter\def\csname cvlo@ext1.ext1|det_calibrated|aware|presence|f5tts|P1\endcsname{0.755}
\expandafter\def\csname cvhi@ext1.ext1|det_calibrated|aware|presence|f5tts|P1\endcsname{0.859}
\expandafter\def\csname cvn@ext1.ext1|det_calibrated|aware|presence|f5tts|P1\endcsname{241}
\expandafter\def\csname cvd@ext1.ext1|det_calibrated|aware|presence|f5tts|P1\endcsname{298}
\expandafter\def\csname cv@ext1.ext1|det_calibrated|aware|presence|f5tts|P1+A\endcsname{0.691}
\expandafter\def\csname cvlo@ext1.ext1|det_calibrated|aware|presence|f5tts|P1+A\endcsname{0.635}
\expandafter\def\csname cvhi@ext1.ext1|det_calibrated|aware|presence|f5tts|P1+A\endcsname{0.747}
\expandafter\def\csname cvn@ext1.ext1|det_calibrated|aware|presence|f5tts|P1+A\endcsname{206}
\expandafter\def\csname cvd@ext1.ext1|det_calibrated|aware|presence|f5tts|P1+A\endcsname{298}
\expandafter\def\csname cv@ext1.ext1|det_calibrated|aware|presence|f5tts|P2\endcsname{0.715}
\expandafter\def\csname cvlo@ext1.ext1|det_calibrated|aware|presence|f5tts|P2\endcsname{0.652}
\expandafter\def\csname cvhi@ext1.ext1|det_calibrated|aware|presence|f5tts|P2\endcsname{0.776}
\expandafter\def\csname cvn@ext1.ext1|det_calibrated|aware|presence|f5tts|P2\endcsname{213}
\expandafter\def\csname cvd@ext1.ext1|det_calibrated|aware|presence|f5tts|P2\endcsname{298}
\expandafter\def\csname cv@ext1.ext1|det_calibrated|aware|presence|f5tts|P2+A\endcsname{0.507}
\expandafter\def\csname cvlo@ext1.ext1|det_calibrated|aware|presence|f5tts|P2+A\endcsname{0.438}
\expandafter\def\csname cvhi@ext1.ext1|det_calibrated|aware|presence|f5tts|P2+A\endcsname{0.573}
\expandafter\def\csname cvn@ext1.ext1|det_calibrated|aware|presence|f5tts|P2+A\endcsname{151}
\expandafter\def\csname cvd@ext1.ext1|det_calibrated|aware|presence|f5tts|P2+A\endcsname{298}
\expandafter\def\csname cv@ext1.ext1|det_calibrated|aware|presence|f5tts|P3\endcsname{0.53}
\expandafter\def\csname cvlo@ext1.ext1|det_calibrated|aware|presence|f5tts|P3\endcsname{0.471}
\expandafter\def\csname cvhi@ext1.ext1|det_calibrated|aware|presence|f5tts|P3\endcsname{0.588}
\expandafter\def\csname cvn@ext1.ext1|det_calibrated|aware|presence|f5tts|P3\endcsname{158}
\expandafter\def\csname cvd@ext1.ext1|det_calibrated|aware|presence|f5tts|P3\endcsname{298}
\expandafter\def\csname cv@ext1.ext1|det_calibrated|aware|presence|f5tts|P3+A\endcsname{0.493}
\expandafter\def\csname cvlo@ext1.ext1|det_calibrated|aware|presence|f5tts|P3+A\endcsname{0.426}
\expandafter\def\csname cvhi@ext1.ext1|det_calibrated|aware|presence|f5tts|P3+A\endcsname{0.56}
\expandafter\def\csname cvn@ext1.ext1|det_calibrated|aware|presence|f5tts|P3+A\endcsname{147}
\expandafter\def\csname cvd@ext1.ext1|det_calibrated|aware|presence|f5tts|P3+A\endcsname{298}
\expandafter\def\csname cv@ext1.ext1|det_calibrated|aware|presence|f5tts|P4a\endcsname{0.0537}
\expandafter\def\csname cvlo@ext1.ext1|det_calibrated|aware|presence|f5tts|P4a\endcsname{0.03}
\expandafter\def\csname cvhi@ext1.ext1|det_calibrated|aware|presence|f5tts|P4a\endcsname{0.0814}
\expandafter\def\csname cvn@ext1.ext1|det_calibrated|aware|presence|f5tts|P4a\endcsname{16}
\expandafter\def\csname cvd@ext1.ext1|det_calibrated|aware|presence|f5tts|P4a\endcsname{298}
\expandafter\def\csname cv@ext1.ext1|det_calibrated|aware|presence|f5tts|P4a+A\endcsname{0.0503}
\expandafter\def\csname cvlo@ext1.ext1|det_calibrated|aware|presence|f5tts|P4a+A\endcsname{0.0237}
\expandafter\def\csname cvhi@ext1.ext1|det_calibrated|aware|presence|f5tts|P4a+A\endcsname{0.0817}
\expandafter\def\csname cvn@ext1.ext1|det_calibrated|aware|presence|f5tts|P4a+A\endcsname{15}
\expandafter\def\csname cvd@ext1.ext1|det_calibrated|aware|presence|f5tts|P4a+A\endcsname{298}
\expandafter\def\csname cv@ext1.ext1|det_calibrated|craw|payload10|chatterbox|C0\endcsname{0}
\expandafter\def\csname cvlo@ext1.ext1|det_calibrated|craw|payload10|chatterbox|C0\endcsname{0}
\expandafter\def\csname cvhi@ext1.ext1|det_calibrated|craw|payload10|chatterbox|C0\endcsname{0}
\expandafter\def\csname cvn@ext1.ext1|det_calibrated|craw|payload10|chatterbox|C0\endcsname{0}
\expandafter\def\csname cvd@ext1.ext1|det_calibrated|craw|payload10|chatterbox|C0\endcsname{300}
\expandafter\def\csname cv@ext1.ext1|det_calibrated|craw|payload10|chatterbox|P1\endcsname{1}
\expandafter\def\csname cvlo@ext1.ext1|det_calibrated|craw|payload10|chatterbox|P1\endcsname{1}
\expandafter\def\csname cvhi@ext1.ext1|det_calibrated|craw|payload10|chatterbox|P1\endcsname{1}
\expandafter\def\csname cvn@ext1.ext1|det_calibrated|craw|payload10|chatterbox|P1\endcsname{300}
\expandafter\def\csname cvd@ext1.ext1|det_calibrated|craw|payload10|chatterbox|P1\endcsname{300}
\expandafter\def\csname cv@ext1.ext1|det_calibrated|craw|payload10|chatterbox|P1+A\endcsname{0}
\expandafter\def\csname cvlo@ext1.ext1|det_calibrated|craw|payload10|chatterbox|P1+A\endcsname{0}
\expandafter\def\csname cvhi@ext1.ext1|det_calibrated|craw|payload10|chatterbox|P1+A\endcsname{0}
\expandafter\def\csname cvn@ext1.ext1|det_calibrated|craw|payload10|chatterbox|P1+A\endcsname{0}
\expandafter\def\csname cvd@ext1.ext1|det_calibrated|craw|payload10|chatterbox|P1+A\endcsname{300}
\expandafter\def\csname cv@ext1.ext1|det_calibrated|craw|payload10|chatterbox|P2\endcsname{0}
\expandafter\def\csname cvlo@ext1.ext1|det_calibrated|craw|payload10|chatterbox|P2\endcsname{0}
\expandafter\def\csname cvhi@ext1.ext1|det_calibrated|craw|payload10|chatterbox|P2\endcsname{0}
\expandafter\def\csname cvn@ext1.ext1|det_calibrated|craw|payload10|chatterbox|P2\endcsname{0}
\expandafter\def\csname cvd@ext1.ext1|det_calibrated|craw|payload10|chatterbox|P2\endcsname{300}
\expandafter\def\csname cv@ext1.ext1|det_calibrated|craw|payload10|chatterbox|P2+A\endcsname{1}
\expandafter\def\csname cvlo@ext1.ext1|det_calibrated|craw|payload10|chatterbox|P2+A\endcsname{1}
\expandafter\def\csname cvhi@ext1.ext1|det_calibrated|craw|payload10|chatterbox|P2+A\endcsname{1}
\expandafter\def\csname cvn@ext1.ext1|det_calibrated|craw|payload10|chatterbox|P2+A\endcsname{300}
\expandafter\def\csname cvd@ext1.ext1|det_calibrated|craw|payload10|chatterbox|P2+A\endcsname{300}
\expandafter\def\csname cv@ext1.ext1|det_calibrated|craw|payload10|chatterbox|P3\endcsname{0}
\expandafter\def\csname cvlo@ext1.ext1|det_calibrated|craw|payload10|chatterbox|P3\endcsname{0}
\expandafter\def\csname cvhi@ext1.ext1|det_calibrated|craw|payload10|chatterbox|P3\endcsname{0}
\expandafter\def\csname cvn@ext1.ext1|det_calibrated|craw|payload10|chatterbox|P3\endcsname{0}
\expandafter\def\csname cvd@ext1.ext1|det_calibrated|craw|payload10|chatterbox|P3\endcsname{300}
\expandafter\def\csname cv@ext1.ext1|det_calibrated|craw|payload10|chatterbox|P3+A\endcsname{0}
\expandafter\def\csname cvlo@ext1.ext1|det_calibrated|craw|payload10|chatterbox|P3+A\endcsname{0}
\expandafter\def\csname cvhi@ext1.ext1|det_calibrated|craw|payload10|chatterbox|P3+A\endcsname{0}
\expandafter\def\csname cvn@ext1.ext1|det_calibrated|craw|payload10|chatterbox|P3+A\endcsname{0}
\expandafter\def\csname cvd@ext1.ext1|det_calibrated|craw|payload10|chatterbox|P3+A\endcsname{300}
\expandafter\def\csname cv@ext1.ext1|det_calibrated|craw|payload10|chatterbox|P4a\endcsname{0.997}
\expandafter\def\csname cvlo@ext1.ext1|det_calibrated|craw|payload10|chatterbox|P4a\endcsname{0.99}
\expandafter\def\csname cvhi@ext1.ext1|det_calibrated|craw|payload10|chatterbox|P4a\endcsname{1}
\expandafter\def\csname cvn@ext1.ext1|det_calibrated|craw|payload10|chatterbox|P4a\endcsname{299}
\expandafter\def\csname cvd@ext1.ext1|det_calibrated|craw|payload10|chatterbox|P4a\endcsname{300}
\expandafter\def\csname cv@ext1.ext1|det_calibrated|craw|payload10|chatterbox|P4a+A\endcsname{0.983}
\expandafter\def\csname cvlo@ext1.ext1|det_calibrated|craw|payload10|chatterbox|P4a+A\endcsname{0.964}
\expandafter\def\csname cvhi@ext1.ext1|det_calibrated|craw|payload10|chatterbox|P4a+A\endcsname{0.997}
\expandafter\def\csname cvn@ext1.ext1|det_calibrated|craw|payload10|chatterbox|P4a+A\endcsname{295}
\expandafter\def\csname cvd@ext1.ext1|det_calibrated|craw|payload10|chatterbox|P4a+A\endcsname{300}
\expandafter\def\csname cv@ext1.ext1|det_calibrated|craw|payload10|cosyvoice2|C0\endcsname{0}
\expandafter\def\csname cvlo@ext1.ext1|det_calibrated|craw|payload10|cosyvoice2|C0\endcsname{0}
\expandafter\def\csname cvhi@ext1.ext1|det_calibrated|craw|payload10|cosyvoice2|C0\endcsname{0}
\expandafter\def\csname cvn@ext1.ext1|det_calibrated|craw|payload10|cosyvoice2|C0\endcsname{0}
\expandafter\def\csname cvd@ext1.ext1|det_calibrated|craw|payload10|cosyvoice2|C0\endcsname{300}
\expandafter\def\csname cv@ext1.ext1|det_calibrated|craw|payload10|cosyvoice2|P1\endcsname{1}
\expandafter\def\csname cvlo@ext1.ext1|det_calibrated|craw|payload10|cosyvoice2|P1\endcsname{1}
\expandafter\def\csname cvhi@ext1.ext1|det_calibrated|craw|payload10|cosyvoice2|P1\endcsname{1}
\expandafter\def\csname cvn@ext1.ext1|det_calibrated|craw|payload10|cosyvoice2|P1\endcsname{300}
\expandafter\def\csname cvd@ext1.ext1|det_calibrated|craw|payload10|cosyvoice2|P1\endcsname{300}
\expandafter\def\csname cv@ext1.ext1|det_calibrated|craw|payload10|cosyvoice2|P1+A\endcsname{0}
\expandafter\def\csname cvlo@ext1.ext1|det_calibrated|craw|payload10|cosyvoice2|P1+A\endcsname{0}
\expandafter\def\csname cvhi@ext1.ext1|det_calibrated|craw|payload10|cosyvoice2|P1+A\endcsname{0}
\expandafter\def\csname cvn@ext1.ext1|det_calibrated|craw|payload10|cosyvoice2|P1+A\endcsname{0}
\expandafter\def\csname cvd@ext1.ext1|det_calibrated|craw|payload10|cosyvoice2|P1+A\endcsname{300}
\expandafter\def\csname cv@ext1.ext1|det_calibrated|craw|payload10|cosyvoice2|P2\endcsname{0}
\expandafter\def\csname cvlo@ext1.ext1|det_calibrated|craw|payload10|cosyvoice2|P2\endcsname{0}
\expandafter\def\csname cvhi@ext1.ext1|det_calibrated|craw|payload10|cosyvoice2|P2\endcsname{0}
\expandafter\def\csname cvn@ext1.ext1|det_calibrated|craw|payload10|cosyvoice2|P2\endcsname{0}
\expandafter\def\csname cvd@ext1.ext1|det_calibrated|craw|payload10|cosyvoice2|P2\endcsname{300}
\expandafter\def\csname cv@ext1.ext1|det_calibrated|craw|payload10|cosyvoice2|P2+A\endcsname{1}
\expandafter\def\csname cvlo@ext1.ext1|det_calibrated|craw|payload10|cosyvoice2|P2+A\endcsname{1}
\expandafter\def\csname cvhi@ext1.ext1|det_calibrated|craw|payload10|cosyvoice2|P2+A\endcsname{1}
\expandafter\def\csname cvn@ext1.ext1|det_calibrated|craw|payload10|cosyvoice2|P2+A\endcsname{300}
\expandafter\def\csname cvd@ext1.ext1|det_calibrated|craw|payload10|cosyvoice2|P2+A\endcsname{300}
\expandafter\def\csname cv@ext1.ext1|det_calibrated|craw|payload10|cosyvoice2|P3\endcsname{0}
\expandafter\def\csname cvlo@ext1.ext1|det_calibrated|craw|payload10|cosyvoice2|P3\endcsname{0}
\expandafter\def\csname cvhi@ext1.ext1|det_calibrated|craw|payload10|cosyvoice2|P3\endcsname{0}
\expandafter\def\csname cvn@ext1.ext1|det_calibrated|craw|payload10|cosyvoice2|P3\endcsname{0}
\expandafter\def\csname cvd@ext1.ext1|det_calibrated|craw|payload10|cosyvoice2|P3\endcsname{300}
\expandafter\def\csname cv@ext1.ext1|det_calibrated|craw|payload10|cosyvoice2|P3+A\endcsname{0}
\expandafter\def\csname cvlo@ext1.ext1|det_calibrated|craw|payload10|cosyvoice2|P3+A\endcsname{0}
\expandafter\def\csname cvhi@ext1.ext1|det_calibrated|craw|payload10|cosyvoice2|P3+A\endcsname{0}
\expandafter\def\csname cvn@ext1.ext1|det_calibrated|craw|payload10|cosyvoice2|P3+A\endcsname{0}
\expandafter\def\csname cvd@ext1.ext1|det_calibrated|craw|payload10|cosyvoice2|P3+A\endcsname{300}
\expandafter\def\csname cv@ext1.ext1|det_calibrated|craw|payload10|cosyvoice2|P4a\endcsname{0.99}
\expandafter\def\csname cvlo@ext1.ext1|det_calibrated|craw|payload10|cosyvoice2|P4a\endcsname{0.977}
\expandafter\def\csname cvhi@ext1.ext1|det_calibrated|craw|payload10|cosyvoice2|P4a\endcsname{1}
\expandafter\def\csname cvn@ext1.ext1|det_calibrated|craw|payload10|cosyvoice2|P4a\endcsname{297}
\expandafter\def\csname cvd@ext1.ext1|det_calibrated|craw|payload10|cosyvoice2|P4a\endcsname{300}
\expandafter\def\csname cv@ext1.ext1|det_calibrated|craw|payload10|cosyvoice2|P4a+A\endcsname{0.99}
\expandafter\def\csname cvlo@ext1.ext1|det_calibrated|craw|payload10|cosyvoice2|P4a+A\endcsname{0.977}
\expandafter\def\csname cvhi@ext1.ext1|det_calibrated|craw|payload10|cosyvoice2|P4a+A\endcsname{1}
\expandafter\def\csname cvn@ext1.ext1|det_calibrated|craw|payload10|cosyvoice2|P4a+A\endcsname{297}
\expandafter\def\csname cvd@ext1.ext1|det_calibrated|craw|payload10|cosyvoice2|P4a+A\endcsname{300}
\expandafter\def\csname cv@ext1.ext1|det_calibrated|craw|payload10|f5tts|C0\endcsname{0}
\expandafter\def\csname cvlo@ext1.ext1|det_calibrated|craw|payload10|f5tts|C0\endcsname{0}
\expandafter\def\csname cvhi@ext1.ext1|det_calibrated|craw|payload10|f5tts|C0\endcsname{0}
\expandafter\def\csname cvn@ext1.ext1|det_calibrated|craw|payload10|f5tts|C0\endcsname{0}
\expandafter\def\csname cvd@ext1.ext1|det_calibrated|craw|payload10|f5tts|C0\endcsname{298}
\expandafter\def\csname cv@ext1.ext1|det_calibrated|craw|payload10|f5tts|P1\endcsname{0.997}
\expandafter\def\csname cvlo@ext1.ext1|det_calibrated|craw|payload10|f5tts|P1\endcsname{0.99}
\expandafter\def\csname cvhi@ext1.ext1|det_calibrated|craw|payload10|f5tts|P1\endcsname{1}
\expandafter\def\csname cvn@ext1.ext1|det_calibrated|craw|payload10|f5tts|P1\endcsname{297}
\expandafter\def\csname cvd@ext1.ext1|det_calibrated|craw|payload10|f5tts|P1\endcsname{298}
\expandafter\def\csname cv@ext1.ext1|det_calibrated|craw|payload10|f5tts|P1+A\endcsname{0}
\expandafter\def\csname cvlo@ext1.ext1|det_calibrated|craw|payload10|f5tts|P1+A\endcsname{0}
\expandafter\def\csname cvhi@ext1.ext1|det_calibrated|craw|payload10|f5tts|P1+A\endcsname{0}
\expandafter\def\csname cvn@ext1.ext1|det_calibrated|craw|payload10|f5tts|P1+A\endcsname{0}
\expandafter\def\csname cvd@ext1.ext1|det_calibrated|craw|payload10|f5tts|P1+A\endcsname{298}
\expandafter\def\csname cv@ext1.ext1|det_calibrated|craw|payload10|f5tts|P2\endcsname{0}
\expandafter\def\csname cvlo@ext1.ext1|det_calibrated|craw|payload10|f5tts|P2\endcsname{0}
\expandafter\def\csname cvhi@ext1.ext1|det_calibrated|craw|payload10|f5tts|P2\endcsname{0}
\expandafter\def\csname cvn@ext1.ext1|det_calibrated|craw|payload10|f5tts|P2\endcsname{0}
\expandafter\def\csname cvd@ext1.ext1|det_calibrated|craw|payload10|f5tts|P2\endcsname{298}
\expandafter\def\csname cv@ext1.ext1|det_calibrated|craw|payload10|f5tts|P2+A\endcsname{0.997}
\expandafter\def\csname cvlo@ext1.ext1|det_calibrated|craw|payload10|f5tts|P2+A\endcsname{0.99}
\expandafter\def\csname cvhi@ext1.ext1|det_calibrated|craw|payload10|f5tts|P2+A\endcsname{1}
\expandafter\def\csname cvn@ext1.ext1|det_calibrated|craw|payload10|f5tts|P2+A\endcsname{297}
\expandafter\def\csname cvd@ext1.ext1|det_calibrated|craw|payload10|f5tts|P2+A\endcsname{298}
\expandafter\def\csname cv@ext1.ext1|det_calibrated|craw|payload10|f5tts|P3\endcsname{0}
\expandafter\def\csname cvlo@ext1.ext1|det_calibrated|craw|payload10|f5tts|P3\endcsname{0}
\expandafter\def\csname cvhi@ext1.ext1|det_calibrated|craw|payload10|f5tts|P3\endcsname{0}
\expandafter\def\csname cvn@ext1.ext1|det_calibrated|craw|payload10|f5tts|P3\endcsname{0}
\expandafter\def\csname cvd@ext1.ext1|det_calibrated|craw|payload10|f5tts|P3\endcsname{298}
\expandafter\def\csname cv@ext1.ext1|det_calibrated|craw|payload10|f5tts|P3+A\endcsname{0}
\expandafter\def\csname cvlo@ext1.ext1|det_calibrated|craw|payload10|f5tts|P3+A\endcsname{0}
\expandafter\def\csname cvhi@ext1.ext1|det_calibrated|craw|payload10|f5tts|P3+A\endcsname{0}
\expandafter\def\csname cvn@ext1.ext1|det_calibrated|craw|payload10|f5tts|P3+A\endcsname{0}
\expandafter\def\csname cvd@ext1.ext1|det_calibrated|craw|payload10|f5tts|P3+A\endcsname{298}
\expandafter\def\csname cv@ext1.ext1|det_calibrated|craw|payload10|f5tts|P4a\endcsname{0.97}
\expandafter\def\csname cvlo@ext1.ext1|det_calibrated|craw|payload10|f5tts|P4a\endcsname{0.947}
\expandafter\def\csname cvhi@ext1.ext1|det_calibrated|craw|payload10|f5tts|P4a\endcsname{0.987}
\expandafter\def\csname cvn@ext1.ext1|det_calibrated|craw|payload10|f5tts|P4a\endcsname{289}
\expandafter\def\csname cvd@ext1.ext1|det_calibrated|craw|payload10|f5tts|P4a\endcsname{298}
\expandafter\def\csname cv@ext1.ext1|det_calibrated|craw|payload10|f5tts|P4a+A\endcsname{0.96}
\expandafter\def\csname cvlo@ext1.ext1|det_calibrated|craw|payload10|f5tts|P4a+A\endcsname{0.933}
\expandafter\def\csname cvhi@ext1.ext1|det_calibrated|craw|payload10|f5tts|P4a+A\endcsname{0.983}
\expandafter\def\csname cvn@ext1.ext1|det_calibrated|craw|payload10|f5tts|P4a+A\endcsname{286}
\expandafter\def\csname cvd@ext1.ext1|det_calibrated|craw|payload10|f5tts|P4a+A\endcsname{298}
\expandafter\def\csname cv@ext1.ext1|det_calibrated|perth|presence|chatterbox|C0\endcsname{1}
\expandafter\def\csname cvlo@ext1.ext1|det_calibrated|perth|presence|chatterbox|C0\endcsname{1}
\expandafter\def\csname cvhi@ext1.ext1|det_calibrated|perth|presence|chatterbox|C0\endcsname{1}
\expandafter\def\csname cvn@ext1.ext1|det_calibrated|perth|presence|chatterbox|C0\endcsname{300}
\expandafter\def\csname cvd@ext1.ext1|det_calibrated|perth|presence|chatterbox|C0\endcsname{300}
\expandafter\def\csname cv@ext1.ext1|det_calibrated|perth|presence|chatterbox|P1\endcsname{0.973}
\expandafter\def\csname cvlo@ext1.ext1|det_calibrated|perth|presence|chatterbox|P1\endcsname{0.956}
\expandafter\def\csname cvhi@ext1.ext1|det_calibrated|perth|presence|chatterbox|P1\endcsname{0.99}
\expandafter\def\csname cvn@ext1.ext1|det_calibrated|perth|presence|chatterbox|P1\endcsname{292}
\expandafter\def\csname cvd@ext1.ext1|det_calibrated|perth|presence|chatterbox|P1\endcsname{300}
\expandafter\def\csname cv@ext1.ext1|det_calibrated|perth|presence|chatterbox|P1+A\endcsname{0.943}
\expandafter\def\csname cvlo@ext1.ext1|det_calibrated|perth|presence|chatterbox|P1+A\endcsname{0.907}
\expandafter\def\csname cvhi@ext1.ext1|det_calibrated|perth|presence|chatterbox|P1+A\endcsname{0.974}
\expandafter\def\csname cvn@ext1.ext1|det_calibrated|perth|presence|chatterbox|P1+A\endcsname{283}
\expandafter\def\csname cvd@ext1.ext1|det_calibrated|perth|presence|chatterbox|P1+A\endcsname{300}
\expandafter\def\csname cv@ext1.ext1|det_calibrated|perth|presence|chatterbox|P2\endcsname{0.917}
\expandafter\def\csname cvlo@ext1.ext1|det_calibrated|perth|presence|chatterbox|P2\endcsname{0.883}
\expandafter\def\csname cvhi@ext1.ext1|det_calibrated|perth|presence|chatterbox|P2\endcsname{0.947}
\expandafter\def\csname cvn@ext1.ext1|det_calibrated|perth|presence|chatterbox|P2\endcsname{275}
\expandafter\def\csname cvd@ext1.ext1|det_calibrated|perth|presence|chatterbox|P2\endcsname{300}
\expandafter\def\csname cv@ext1.ext1|det_calibrated|perth|presence|chatterbox|P2+A\endcsname{0.687}
\expandafter\def\csname cvlo@ext1.ext1|det_calibrated|perth|presence|chatterbox|P2+A\endcsname{0.622}
\expandafter\def\csname cvhi@ext1.ext1|det_calibrated|perth|presence|chatterbox|P2+A\endcsname{0.743}
\expandafter\def\csname cvn@ext1.ext1|det_calibrated|perth|presence|chatterbox|P2+A\endcsname{206}
\expandafter\def\csname cvd@ext1.ext1|det_calibrated|perth|presence|chatterbox|P2+A\endcsname{300}
\expandafter\def\csname cv@ext1.ext1|det_calibrated|perth|presence|chatterbox|P3\endcsname{0.797}
\expandafter\def\csname cvlo@ext1.ext1|det_calibrated|perth|presence|chatterbox|P3\endcsname{0.733}
\expandafter\def\csname cvhi@ext1.ext1|det_calibrated|perth|presence|chatterbox|P3\endcsname{0.856}
\expandafter\def\csname cvn@ext1.ext1|det_calibrated|perth|presence|chatterbox|P3\endcsname{239}
\expandafter\def\csname cvd@ext1.ext1|det_calibrated|perth|presence|chatterbox|P3\endcsname{300}
\expandafter\def\csname cv@ext1.ext1|det_calibrated|perth|presence|chatterbox|P3+A\endcsname{0.557}
\expandafter\def\csname cvlo@ext1.ext1|det_calibrated|perth|presence|chatterbox|P3+A\endcsname{0.475}
\expandafter\def\csname cvhi@ext1.ext1|det_calibrated|perth|presence|chatterbox|P3+A\endcsname{0.639}
\expandafter\def\csname cvn@ext1.ext1|det_calibrated|perth|presence|chatterbox|P3+A\endcsname{167}
\expandafter\def\csname cvd@ext1.ext1|det_calibrated|perth|presence|chatterbox|P3+A\endcsname{300}
\expandafter\def\csname cv@ext1.ext1|det_calibrated|perth|presence|chatterbox|P4a\endcsname{0.26}
\expandafter\def\csname cvlo@ext1.ext1|det_calibrated|perth|presence|chatterbox|P4a\endcsname{0.188}
\expandafter\def\csname cvhi@ext1.ext1|det_calibrated|perth|presence|chatterbox|P4a\endcsname{0.332}
\expandafter\def\csname cvn@ext1.ext1|det_calibrated|perth|presence|chatterbox|P4a\endcsname{78}
\expandafter\def\csname cvd@ext1.ext1|det_calibrated|perth|presence|chatterbox|P4a\endcsname{300}
\expandafter\def\csname cv@ext1.ext1|det_calibrated|perth|presence|chatterbox|P4a+A\endcsname{0.11}
\expandafter\def\csname cvlo@ext1.ext1|det_calibrated|perth|presence|chatterbox|P4a+A\endcsname{0.0662}
\expandafter\def\csname cvhi@ext1.ext1|det_calibrated|perth|presence|chatterbox|P4a+A\endcsname{0.161}
\expandafter\def\csname cvn@ext1.ext1|det_calibrated|perth|presence|chatterbox|P4a+A\endcsname{33}
\expandafter\def\csname cvd@ext1.ext1|det_calibrated|perth|presence|chatterbox|P4a+A\endcsname{300}
\expandafter\def\csname cv@ext1.ext1|det_calibrated|perth|presence|cosyvoice2|C0\endcsname{1}
\expandafter\def\csname cvlo@ext1.ext1|det_calibrated|perth|presence|cosyvoice2|C0\endcsname{1}
\expandafter\def\csname cvhi@ext1.ext1|det_calibrated|perth|presence|cosyvoice2|C0\endcsname{1}
\expandafter\def\csname cvn@ext1.ext1|det_calibrated|perth|presence|cosyvoice2|C0\endcsname{300}
\expandafter\def\csname cvd@ext1.ext1|det_calibrated|perth|presence|cosyvoice2|C0\endcsname{300}
\expandafter\def\csname cv@ext1.ext1|det_calibrated|perth|presence|cosyvoice2|P1\endcsname{0.96}
\expandafter\def\csname cvlo@ext1.ext1|det_calibrated|perth|presence|cosyvoice2|P1\endcsname{0.934}
\expandafter\def\csname cvhi@ext1.ext1|det_calibrated|perth|presence|cosyvoice2|P1\endcsname{0.983}
\expandafter\def\csname cvn@ext1.ext1|det_calibrated|perth|presence|cosyvoice2|P1\endcsname{288}
\expandafter\def\csname cvd@ext1.ext1|det_calibrated|perth|presence|cosyvoice2|P1\endcsname{300}
\expandafter\def\csname cv@ext1.ext1|det_calibrated|perth|presence|cosyvoice2|P1+A\endcsname{0.937}
\expandafter\def\csname cvlo@ext1.ext1|det_calibrated|perth|presence|cosyvoice2|P1+A\endcsname{0.905}
\expandafter\def\csname cvhi@ext1.ext1|det_calibrated|perth|presence|cosyvoice2|P1+A\endcsname{0.966}
\expandafter\def\csname cvn@ext1.ext1|det_calibrated|perth|presence|cosyvoice2|P1+A\endcsname{281}
\expandafter\def\csname cvd@ext1.ext1|det_calibrated|perth|presence|cosyvoice2|P1+A\endcsname{300}
\expandafter\def\csname cv@ext1.ext1|det_calibrated|perth|presence|cosyvoice2|P2\endcsname{0.933}
\expandafter\def\csname cvlo@ext1.ext1|det_calibrated|perth|presence|cosyvoice2|P2\endcsname{0.906}
\expandafter\def\csname cvhi@ext1.ext1|det_calibrated|perth|presence|cosyvoice2|P2\endcsname{0.96}
\expandafter\def\csname cvn@ext1.ext1|det_calibrated|perth|presence|cosyvoice2|P2\endcsname{280}
\expandafter\def\csname cvd@ext1.ext1|det_calibrated|perth|presence|cosyvoice2|P2\endcsname{300}
\expandafter\def\csname cv@ext1.ext1|det_calibrated|perth|presence|cosyvoice2|P2+A\endcsname{0.823}
\expandafter\def\csname cvlo@ext1.ext1|det_calibrated|perth|presence|cosyvoice2|P2+A\endcsname{0.769}
\expandafter\def\csname cvhi@ext1.ext1|det_calibrated|perth|presence|cosyvoice2|P2+A\endcsname{0.87}
\expandafter\def\csname cvn@ext1.ext1|det_calibrated|perth|presence|cosyvoice2|P2+A\endcsname{247}
\expandafter\def\csname cvd@ext1.ext1|det_calibrated|perth|presence|cosyvoice2|P2+A\endcsname{300}
\expandafter\def\csname cv@ext1.ext1|det_calibrated|perth|presence|cosyvoice2|P3\endcsname{0.727}
\expandafter\def\csname cvlo@ext1.ext1|det_calibrated|perth|presence|cosyvoice2|P3\endcsname{0.659}
\expandafter\def\csname cvhi@ext1.ext1|det_calibrated|perth|presence|cosyvoice2|P3\endcsname{0.795}
\expandafter\def\csname cvn@ext1.ext1|det_calibrated|perth|presence|cosyvoice2|P3\endcsname{218}
\expandafter\def\csname cvd@ext1.ext1|det_calibrated|perth|presence|cosyvoice2|P3\endcsname{300}
\expandafter\def\csname cv@ext1.ext1|det_calibrated|perth|presence|cosyvoice2|P3+A\endcsname{0.513}
\expandafter\def\csname cvlo@ext1.ext1|det_calibrated|perth|presence|cosyvoice2|P3+A\endcsname{0.424}
\expandafter\def\csname cvhi@ext1.ext1|det_calibrated|perth|presence|cosyvoice2|P3+A\endcsname{0.596}
\expandafter\def\csname cvn@ext1.ext1|det_calibrated|perth|presence|cosyvoice2|P3+A\endcsname{154}
\expandafter\def\csname cvd@ext1.ext1|det_calibrated|perth|presence|cosyvoice2|P3+A\endcsname{300}
\expandafter\def\csname cv@ext1.ext1|det_calibrated|perth|presence|cosyvoice2|P4a\endcsname{0.153}
\expandafter\def\csname cvlo@ext1.ext1|det_calibrated|perth|presence|cosyvoice2|P4a\endcsname{0.0957}
\expandafter\def\csname cvhi@ext1.ext1|det_calibrated|perth|presence|cosyvoice2|P4a\endcsname{0.215}
\expandafter\def\csname cvn@ext1.ext1|det_calibrated|perth|presence|cosyvoice2|P4a\endcsname{46}
\expandafter\def\csname cvd@ext1.ext1|det_calibrated|perth|presence|cosyvoice2|P4a\endcsname{300}
\expandafter\def\csname cv@ext1.ext1|det_calibrated|perth|presence|cosyvoice2|P4a+A\endcsname{0.113}
\expandafter\def\csname cvlo@ext1.ext1|det_calibrated|perth|presence|cosyvoice2|P4a+A\endcsname{0.0658}
\expandafter\def\csname cvhi@ext1.ext1|det_calibrated|perth|presence|cosyvoice2|P4a+A\endcsname{0.167}
\expandafter\def\csname cvn@ext1.ext1|det_calibrated|perth|presence|cosyvoice2|P4a+A\endcsname{34}
\expandafter\def\csname cvd@ext1.ext1|det_calibrated|perth|presence|cosyvoice2|P4a+A\endcsname{300}
\expandafter\def\csname cv@ext1.ext1|det_calibrated|perth|presence|f5tts|C0\endcsname{1}
\expandafter\def\csname cvlo@ext1.ext1|det_calibrated|perth|presence|f5tts|C0\endcsname{1}
\expandafter\def\csname cvhi@ext1.ext1|det_calibrated|perth|presence|f5tts|C0\endcsname{1}
\expandafter\def\csname cvn@ext1.ext1|det_calibrated|perth|presence|f5tts|C0\endcsname{298}
\expandafter\def\csname cvd@ext1.ext1|det_calibrated|perth|presence|f5tts|C0\endcsname{298}
\expandafter\def\csname cv@ext1.ext1|det_calibrated|perth|presence|f5tts|P1\endcsname{0.661}
\expandafter\def\csname cvlo@ext1.ext1|det_calibrated|perth|presence|f5tts|P1\endcsname{0.594}
\expandafter\def\csname cvhi@ext1.ext1|det_calibrated|perth|presence|f5tts|P1\endcsname{0.729}
\expandafter\def\csname cvn@ext1.ext1|det_calibrated|perth|presence|f5tts|P1\endcsname{197}
\expandafter\def\csname cvd@ext1.ext1|det_calibrated|perth|presence|f5tts|P1\endcsname{298}
\expandafter\def\csname cv@ext1.ext1|det_calibrated|perth|presence|f5tts|P1+A\endcsname{0.708}
\expandafter\def\csname cvlo@ext1.ext1|det_calibrated|perth|presence|f5tts|P1+A\endcsname{0.639}
\expandafter\def\csname cvhi@ext1.ext1|det_calibrated|perth|presence|f5tts|P1+A\endcsname{0.774}
\expandafter\def\csname cvn@ext1.ext1|det_calibrated|perth|presence|f5tts|P1+A\endcsname{211}
\expandafter\def\csname cvd@ext1.ext1|det_calibrated|perth|presence|f5tts|P1+A\endcsname{298}
\expandafter\def\csname cv@ext1.ext1|det_calibrated|perth|presence|f5tts|P2\endcsname{0.534}
\expandafter\def\csname cvlo@ext1.ext1|det_calibrated|perth|presence|f5tts|P2\endcsname{0.47}
\expandafter\def\csname cvhi@ext1.ext1|det_calibrated|perth|presence|f5tts|P2\endcsname{0.596}
\expandafter\def\csname cvn@ext1.ext1|det_calibrated|perth|presence|f5tts|P2\endcsname{159}
\expandafter\def\csname cvd@ext1.ext1|det_calibrated|perth|presence|f5tts|P2\endcsname{298}
\expandafter\def\csname cv@ext1.ext1|det_calibrated|perth|presence|f5tts|P2+A\endcsname{0.352}
\expandafter\def\csname cvlo@ext1.ext1|det_calibrated|perth|presence|f5tts|P2+A\endcsname{0.282}
\expandafter\def\csname cvhi@ext1.ext1|det_calibrated|perth|presence|f5tts|P2+A\endcsname{0.421}
\expandafter\def\csname cvn@ext1.ext1|det_calibrated|perth|presence|f5tts|P2+A\endcsname{105}
\expandafter\def\csname cvd@ext1.ext1|det_calibrated|perth|presence|f5tts|P2+A\endcsname{298}
\expandafter\def\csname cv@ext1.ext1|det_calibrated|perth|presence|f5tts|P3\endcsname{0.678}
\expandafter\def\csname cvlo@ext1.ext1|det_calibrated|perth|presence|f5tts|P3\endcsname{0.603}
\expandafter\def\csname cvhi@ext1.ext1|det_calibrated|perth|presence|f5tts|P3\endcsname{0.752}
\expandafter\def\csname cvn@ext1.ext1|det_calibrated|perth|presence|f5tts|P3\endcsname{202}
\expandafter\def\csname cvd@ext1.ext1|det_calibrated|perth|presence|f5tts|P3\endcsname{298}
\expandafter\def\csname cv@ext1.ext1|det_calibrated|perth|presence|f5tts|P3+A\endcsname{0.453}
\expandafter\def\csname cvlo@ext1.ext1|det_calibrated|perth|presence|f5tts|P3+A\endcsname{0.368}
\expandafter\def\csname cvhi@ext1.ext1|det_calibrated|perth|presence|f5tts|P3+A\endcsname{0.537}
\expandafter\def\csname cvn@ext1.ext1|det_calibrated|perth|presence|f5tts|P3+A\endcsname{135}
\expandafter\def\csname cvd@ext1.ext1|det_calibrated|perth|presence|f5tts|P3+A\endcsname{298}
\expandafter\def\csname cv@ext1.ext1|det_calibrated|perth|presence|f5tts|P4a\endcsname{0.279}
\expandafter\def\csname cvlo@ext1.ext1|det_calibrated|perth|presence|f5tts|P4a\endcsname{0.199}
\expandafter\def\csname cvhi@ext1.ext1|det_calibrated|perth|presence|f5tts|P4a\endcsname{0.363}
\expandafter\def\csname cvn@ext1.ext1|det_calibrated|perth|presence|f5tts|P4a\endcsname{83}
\expandafter\def\csname cvd@ext1.ext1|det_calibrated|perth|presence|f5tts|P4a\endcsname{298}
\expandafter\def\csname cv@ext1.ext1|det_calibrated|perth|presence|f5tts|P4a+A\endcsname{0.174}
\expandafter\def\csname cvlo@ext1.ext1|det_calibrated|perth|presence|f5tts|P4a+A\endcsname{0.114}
\expandafter\def\csname cvhi@ext1.ext1|det_calibrated|perth|presence|f5tts|P4a+A\endcsname{0.239}
\expandafter\def\csname cvn@ext1.ext1|det_calibrated|perth|presence|f5tts|P4a+A\endcsname{52}
\expandafter\def\csname cvd@ext1.ext1|det_calibrated|perth|presence|f5tts|P4a+A\endcsname{298}
\expandafter\def\csname cv@ext1.ext1|det_calibrated|timbre|payload10|chatterbox|C0\endcsname{1}
\expandafter\def\csname cvlo@ext1.ext1|det_calibrated|timbre|payload10|chatterbox|C0\endcsname{1}
\expandafter\def\csname cvhi@ext1.ext1|det_calibrated|timbre|payload10|chatterbox|C0\endcsname{1}
\expandafter\def\csname cvn@ext1.ext1|det_calibrated|timbre|payload10|chatterbox|C0\endcsname{300}
\expandafter\def\csname cvd@ext1.ext1|det_calibrated|timbre|payload10|chatterbox|C0\endcsname{300}
\expandafter\def\csname cv@ext1.ext1|det_calibrated|timbre|payload10|chatterbox|P1\endcsname{0.997}
\expandafter\def\csname cvlo@ext1.ext1|det_calibrated|timbre|payload10|chatterbox|P1\endcsname{0.99}
\expandafter\def\csname cvhi@ext1.ext1|det_calibrated|timbre|payload10|chatterbox|P1\endcsname{1}
\expandafter\def\csname cvn@ext1.ext1|det_calibrated|timbre|payload10|chatterbox|P1\endcsname{299}
\expandafter\def\csname cvd@ext1.ext1|det_calibrated|timbre|payload10|chatterbox|P1\endcsname{300}
\expandafter\def\csname cv@ext1.ext1|det_calibrated|timbre|payload10|chatterbox|P1+A\endcsname{0.957}
\expandafter\def\csname cvlo@ext1.ext1|det_calibrated|timbre|payload10|chatterbox|P1+A\endcsname{0.933}
\expandafter\def\csname cvhi@ext1.ext1|det_calibrated|timbre|payload10|chatterbox|P1+A\endcsname{0.98}
\expandafter\def\csname cvn@ext1.ext1|det_calibrated|timbre|payload10|chatterbox|P1+A\endcsname{287}
\expandafter\def\csname cvd@ext1.ext1|det_calibrated|timbre|payload10|chatterbox|P1+A\endcsname{300}
\expandafter\def\csname cv@ext1.ext1|det_calibrated|timbre|payload10|chatterbox|P2\endcsname{0}
\expandafter\def\csname cvlo@ext1.ext1|det_calibrated|timbre|payload10|chatterbox|P2\endcsname{0}
\expandafter\def\csname cvhi@ext1.ext1|det_calibrated|timbre|payload10|chatterbox|P2\endcsname{0}
\expandafter\def\csname cvn@ext1.ext1|det_calibrated|timbre|payload10|chatterbox|P2\endcsname{0}
\expandafter\def\csname cvd@ext1.ext1|det_calibrated|timbre|payload10|chatterbox|P2\endcsname{300}
\expandafter\def\csname cv@ext1.ext1|det_calibrated|timbre|payload10|chatterbox|P2+A\endcsname{0.81}
\expandafter\def\csname cvlo@ext1.ext1|det_calibrated|timbre|payload10|chatterbox|P2+A\endcsname{0.763}
\expandafter\def\csname cvhi@ext1.ext1|det_calibrated|timbre|payload10|chatterbox|P2+A\endcsname{0.854}
\expandafter\def\csname cvn@ext1.ext1|det_calibrated|timbre|payload10|chatterbox|P2+A\endcsname{243}
\expandafter\def\csname cvd@ext1.ext1|det_calibrated|timbre|payload10|chatterbox|P2+A\endcsname{300}
\expandafter\def\csname cv@ext1.ext1|det_calibrated|timbre|payload10|chatterbox|P3\endcsname{0.337}
\expandafter\def\csname cvlo@ext1.ext1|det_calibrated|timbre|payload10|chatterbox|P3\endcsname{0.274}
\expandafter\def\csname cvhi@ext1.ext1|det_calibrated|timbre|payload10|chatterbox|P3\endcsname{0.399}
\expandafter\def\csname cvn@ext1.ext1|det_calibrated|timbre|payload10|chatterbox|P3\endcsname{101}
\expandafter\def\csname cvd@ext1.ext1|det_calibrated|timbre|payload10|chatterbox|P3\endcsname{300}
\expandafter\def\csname cv@ext1.ext1|det_calibrated|timbre|payload10|chatterbox|P3+A\endcsname{0.203}
\expandafter\def\csname cvlo@ext1.ext1|det_calibrated|timbre|payload10|chatterbox|P3+A\endcsname{0.162}
\expandafter\def\csname cvhi@ext1.ext1|det_calibrated|timbre|payload10|chatterbox|P3+A\endcsname{0.246}
\expandafter\def\csname cvn@ext1.ext1|det_calibrated|timbre|payload10|chatterbox|P3+A\endcsname{61}
\expandafter\def\csname cvd@ext1.ext1|det_calibrated|timbre|payload10|chatterbox|P3+A\endcsname{300}
\expandafter\def\csname cv@ext1.ext1|det_calibrated|timbre|payload10|chatterbox|P4a\endcsname{0.08}
\expandafter\def\csname cvlo@ext1.ext1|det_calibrated|timbre|payload10|chatterbox|P4a\endcsname{0.0503}
\expandafter\def\csname cvhi@ext1.ext1|det_calibrated|timbre|payload10|chatterbox|P4a\endcsname{0.112}
\expandafter\def\csname cvn@ext1.ext1|det_calibrated|timbre|payload10|chatterbox|P4a\endcsname{24}
\expandafter\def\csname cvd@ext1.ext1|det_calibrated|timbre|payload10|chatterbox|P4a\endcsname{300}
\expandafter\def\csname cv@ext1.ext1|det_calibrated|timbre|payload10|chatterbox|P4a+A\endcsname{0.03}
\expandafter\def\csname cvlo@ext1.ext1|det_calibrated|timbre|payload10|chatterbox|P4a+A\endcsname{0.0132}
\expandafter\def\csname cvhi@ext1.ext1|det_calibrated|timbre|payload10|chatterbox|P4a+A\endcsname{0.0493}
\expandafter\def\csname cvn@ext1.ext1|det_calibrated|timbre|payload10|chatterbox|P4a+A\endcsname{9}
\expandafter\def\csname cvd@ext1.ext1|det_calibrated|timbre|payload10|chatterbox|P4a+A\endcsname{300}
\expandafter\def\csname cv@ext1.ext1|det_calibrated|timbre|payload10|cosyvoice2|C0\endcsname{1}
\expandafter\def\csname cvlo@ext1.ext1|det_calibrated|timbre|payload10|cosyvoice2|C0\endcsname{1}
\expandafter\def\csname cvhi@ext1.ext1|det_calibrated|timbre|payload10|cosyvoice2|C0\endcsname{1}
\expandafter\def\csname cvn@ext1.ext1|det_calibrated|timbre|payload10|cosyvoice2|C0\endcsname{300}
\expandafter\def\csname cvd@ext1.ext1|det_calibrated|timbre|payload10|cosyvoice2|C0\endcsname{300}
\expandafter\def\csname cv@ext1.ext1|det_calibrated|timbre|payload10|cosyvoice2|P1\endcsname{0.98}
\expandafter\def\csname cvlo@ext1.ext1|det_calibrated|timbre|payload10|cosyvoice2|P1\endcsname{0.963}
\expandafter\def\csname cvhi@ext1.ext1|det_calibrated|timbre|payload10|cosyvoice2|P1\endcsname{0.997}
\expandafter\def\csname cvn@ext1.ext1|det_calibrated|timbre|payload10|cosyvoice2|P1\endcsname{294}
\expandafter\def\csname cvd@ext1.ext1|det_calibrated|timbre|payload10|cosyvoice2|P1\endcsname{300}
\expandafter\def\csname cv@ext1.ext1|det_calibrated|timbre|payload10|cosyvoice2|P1+A\endcsname{0.967}
\expandafter\def\csname cvlo@ext1.ext1|det_calibrated|timbre|payload10|cosyvoice2|P1+A\endcsname{0.948}
\expandafter\def\csname cvhi@ext1.ext1|det_calibrated|timbre|payload10|cosyvoice2|P1+A\endcsname{0.983}
\expandafter\def\csname cvn@ext1.ext1|det_calibrated|timbre|payload10|cosyvoice2|P1+A\endcsname{290}
\expandafter\def\csname cvd@ext1.ext1|det_calibrated|timbre|payload10|cosyvoice2|P1+A\endcsname{300}
\expandafter\def\csname cv@ext1.ext1|det_calibrated|timbre|payload10|cosyvoice2|P2\endcsname{0}
\expandafter\def\csname cvlo@ext1.ext1|det_calibrated|timbre|payload10|cosyvoice2|P2\endcsname{0}
\expandafter\def\csname cvhi@ext1.ext1|det_calibrated|timbre|payload10|cosyvoice2|P2\endcsname{0}
\expandafter\def\csname cvn@ext1.ext1|det_calibrated|timbre|payload10|cosyvoice2|P2\endcsname{0}
\expandafter\def\csname cvd@ext1.ext1|det_calibrated|timbre|payload10|cosyvoice2|P2\endcsname{300}
\expandafter\def\csname cv@ext1.ext1|det_calibrated|timbre|payload10|cosyvoice2|P2+A\endcsname{0.87}
\expandafter\def\csname cvlo@ext1.ext1|det_calibrated|timbre|payload10|cosyvoice2|P2+A\endcsname{0.832}
\expandafter\def\csname cvhi@ext1.ext1|det_calibrated|timbre|payload10|cosyvoice2|P2+A\endcsname{0.907}
\expandafter\def\csname cvn@ext1.ext1|det_calibrated|timbre|payload10|cosyvoice2|P2+A\endcsname{261}
\expandafter\def\csname cvd@ext1.ext1|det_calibrated|timbre|payload10|cosyvoice2|P2+A\endcsname{300}
\expandafter\def\csname cv@ext1.ext1|det_calibrated|timbre|payload10|cosyvoice2|P3\endcsname{0.38}
\expandafter\def\csname cvlo@ext1.ext1|det_calibrated|timbre|payload10|cosyvoice2|P3\endcsname{0.319}
\expandafter\def\csname cvhi@ext1.ext1|det_calibrated|timbre|payload10|cosyvoice2|P3\endcsname{0.444}
\expandafter\def\csname cvn@ext1.ext1|det_calibrated|timbre|payload10|cosyvoice2|P3\endcsname{114}
\expandafter\def\csname cvd@ext1.ext1|det_calibrated|timbre|payload10|cosyvoice2|P3\endcsname{300}
\expandafter\def\csname cv@ext1.ext1|det_calibrated|timbre|payload10|cosyvoice2|P3+A\endcsname{0.227}
\expandafter\def\csname cvlo@ext1.ext1|det_calibrated|timbre|payload10|cosyvoice2|P3+A\endcsname{0.18}
\expandafter\def\csname cvhi@ext1.ext1|det_calibrated|timbre|payload10|cosyvoice2|P3+A\endcsname{0.274}
\expandafter\def\csname cvn@ext1.ext1|det_calibrated|timbre|payload10|cosyvoice2|P3+A\endcsname{68}
\expandafter\def\csname cvd@ext1.ext1|det_calibrated|timbre|payload10|cosyvoice2|P3+A\endcsname{300}
\expandafter\def\csname cv@ext1.ext1|det_calibrated|timbre|payload10|cosyvoice2|P4a\endcsname{0.08}
\expandafter\def\csname cvlo@ext1.ext1|det_calibrated|timbre|payload10|cosyvoice2|P4a\endcsname{0.0493}
\expandafter\def\csname cvhi@ext1.ext1|det_calibrated|timbre|payload10|cosyvoice2|P4a\endcsname{0.113}
\expandafter\def\csname cvn@ext1.ext1|det_calibrated|timbre|payload10|cosyvoice2|P4a\endcsname{24}
\expandafter\def\csname cvd@ext1.ext1|det_calibrated|timbre|payload10|cosyvoice2|P4a\endcsname{300}
\expandafter\def\csname cv@ext1.ext1|det_calibrated|timbre|payload10|cosyvoice2|P4a+A\endcsname{0.0433}
\expandafter\def\csname cvlo@ext1.ext1|det_calibrated|timbre|payload10|cosyvoice2|P4a+A\endcsname{0.0201}
\expandafter\def\csname cvhi@ext1.ext1|det_calibrated|timbre|payload10|cosyvoice2|P4a+A\endcsname{0.0671}
\expandafter\def\csname cvn@ext1.ext1|det_calibrated|timbre|payload10|cosyvoice2|P4a+A\endcsname{13}
\expandafter\def\csname cvd@ext1.ext1|det_calibrated|timbre|payload10|cosyvoice2|P4a+A\endcsname{300}
\expandafter\def\csname cv@ext1.ext1|det_calibrated|timbre|payload10|f5tts|C0\endcsname{1}
\expandafter\def\csname cvlo@ext1.ext1|det_calibrated|timbre|payload10|f5tts|C0\endcsname{1}
\expandafter\def\csname cvhi@ext1.ext1|det_calibrated|timbre|payload10|f5tts|C0\endcsname{1}
\expandafter\def\csname cvn@ext1.ext1|det_calibrated|timbre|payload10|f5tts|C0\endcsname{298}
\expandafter\def\csname cvd@ext1.ext1|det_calibrated|timbre|payload10|f5tts|C0\endcsname{298}
\expandafter\def\csname cv@ext1.ext1|det_calibrated|timbre|payload10|f5tts|P1\endcsname{0.977}
\expandafter\def\csname cvlo@ext1.ext1|det_calibrated|timbre|payload10|f5tts|P1\endcsname{0.959}
\expandafter\def\csname cvhi@ext1.ext1|det_calibrated|timbre|payload10|f5tts|P1\endcsname{0.993}
\expandafter\def\csname cvn@ext1.ext1|det_calibrated|timbre|payload10|f5tts|P1\endcsname{291}
\expandafter\def\csname cvd@ext1.ext1|det_calibrated|timbre|payload10|f5tts|P1\endcsname{298}
\expandafter\def\csname cv@ext1.ext1|det_calibrated|timbre|payload10|f5tts|P1+A\endcsname{0.936}
\expandafter\def\csname cvlo@ext1.ext1|det_calibrated|timbre|payload10|f5tts|P1+A\endcsname{0.907}
\expandafter\def\csname cvhi@ext1.ext1|det_calibrated|timbre|payload10|f5tts|P1+A\endcsname{0.963}
\expandafter\def\csname cvn@ext1.ext1|det_calibrated|timbre|payload10|f5tts|P1+A\endcsname{279}
\expandafter\def\csname cvd@ext1.ext1|det_calibrated|timbre|payload10|f5tts|P1+A\endcsname{298}
\expandafter\def\csname cv@ext1.ext1|det_calibrated|timbre|payload10|f5tts|P2\endcsname{0}
\expandafter\def\csname cvlo@ext1.ext1|det_calibrated|timbre|payload10|f5tts|P2\endcsname{0}
\expandafter\def\csname cvhi@ext1.ext1|det_calibrated|timbre|payload10|f5tts|P2\endcsname{0}
\expandafter\def\csname cvn@ext1.ext1|det_calibrated|timbre|payload10|f5tts|P2\endcsname{0}
\expandafter\def\csname cvd@ext1.ext1|det_calibrated|timbre|payload10|f5tts|P2\endcsname{298}
\expandafter\def\csname cv@ext1.ext1|det_calibrated|timbre|payload10|f5tts|P2+A\endcsname{0.735}
\expandafter\def\csname cvlo@ext1.ext1|det_calibrated|timbre|payload10|f5tts|P2+A\endcsname{0.675}
\expandafter\def\csname cvhi@ext1.ext1|det_calibrated|timbre|payload10|f5tts|P2+A\endcsname{0.79}
\expandafter\def\csname cvn@ext1.ext1|det_calibrated|timbre|payload10|f5tts|P2+A\endcsname{219}
\expandafter\def\csname cvd@ext1.ext1|det_calibrated|timbre|payload10|f5tts|P2+A\endcsname{298}
\expandafter\def\csname cv@ext1.ext1|det_calibrated|timbre|payload10|f5tts|P3\endcsname{0.305}
\expandafter\def\csname cvlo@ext1.ext1|det_calibrated|timbre|payload10|f5tts|P3\endcsname{0.244}
\expandafter\def\csname cvhi@ext1.ext1|det_calibrated|timbre|payload10|f5tts|P3\endcsname{0.368}
\expandafter\def\csname cvn@ext1.ext1|det_calibrated|timbre|payload10|f5tts|P3\endcsname{91}
\expandafter\def\csname cvd@ext1.ext1|det_calibrated|timbre|payload10|f5tts|P3\endcsname{298}
\expandafter\def\csname cv@ext1.ext1|det_calibrated|timbre|payload10|f5tts|P3+A\endcsname{0.181}
\expandafter\def\csname cvlo@ext1.ext1|det_calibrated|timbre|payload10|f5tts|P3+A\endcsname{0.128}
\expandafter\def\csname cvhi@ext1.ext1|det_calibrated|timbre|payload10|f5tts|P3+A\endcsname{0.234}
\expandafter\def\csname cvn@ext1.ext1|det_calibrated|timbre|payload10|f5tts|P3+A\endcsname{54}
\expandafter\def\csname cvd@ext1.ext1|det_calibrated|timbre|payload10|f5tts|P3+A\endcsname{298}
\expandafter\def\csname cv@ext1.ext1|det_calibrated|timbre|payload10|f5tts|P4a\endcsname{0.0738}
\expandafter\def\csname cvlo@ext1.ext1|det_calibrated|timbre|payload10|f5tts|P4a\endcsname{0.0438}
\expandafter\def\csname cvhi@ext1.ext1|det_calibrated|timbre|payload10|f5tts|P4a\endcsname{0.106}
\expandafter\def\csname cvn@ext1.ext1|det_calibrated|timbre|payload10|f5tts|P4a\endcsname{22}
\expandafter\def\csname cvd@ext1.ext1|det_calibrated|timbre|payload10|f5tts|P4a\endcsname{298}
\expandafter\def\csname cv@ext1.ext1|det_calibrated|timbre|payload10|f5tts|P4a+A\endcsname{0.047}
\expandafter\def\csname cvlo@ext1.ext1|det_calibrated|timbre|payload10|f5tts|P4a+A\endcsname{0.024}
\expandafter\def\csname cvhi@ext1.ext1|det_calibrated|timbre|payload10|f5tts|P4a+A\endcsname{0.0729}
\expandafter\def\csname cvn@ext1.ext1|det_calibrated|timbre|payload10|f5tts|P4a+A\endcsname{14}
\expandafter\def\csname cvd@ext1.ext1|det_calibrated|timbre|payload10|f5tts|P4a+A\endcsname{298}
\expandafter\def\csname cv@ext1.ext1|det_default|audioseal_base_a0.5|chatterbox|C0\endcsname{1}
\expandafter\def\csname cvlo@ext1.ext1|det_default|audioseal_base_a0.5|chatterbox|C0\endcsname{1}
\expandafter\def\csname cvhi@ext1.ext1|det_default|audioseal_base_a0.5|chatterbox|C0\endcsname{1}
\expandafter\def\csname cvn@ext1.ext1|det_default|audioseal_base_a0.5|chatterbox|C0\endcsname{300}
\expandafter\def\csname cvd@ext1.ext1|det_default|audioseal_base_a0.5|chatterbox|C0\endcsname{300}
\expandafter\def\csname cv@ext1.ext1|det_default|audioseal_base_a0.5|chatterbox|C1b\endcsname{1}
\expandafter\def\csname cvlo@ext1.ext1|det_default|audioseal_base_a0.5|chatterbox|C1b\endcsname{1}
\expandafter\def\csname cvhi@ext1.ext1|det_default|audioseal_base_a0.5|chatterbox|C1b\endcsname{1}
\expandafter\def\csname cvn@ext1.ext1|det_default|audioseal_base_a0.5|chatterbox|C1b\endcsname{300}
\expandafter\def\csname cvd@ext1.ext1|det_default|audioseal_base_a0.5|chatterbox|C1b\endcsname{300}
\expandafter\def\csname cv@ext1.ext1|det_default|audioseal_base_a0.5|chatterbox|P1\endcsname{0}
\expandafter\def\csname cvlo@ext1.ext1|det_default|audioseal_base_a0.5|chatterbox|P1\endcsname{0}
\expandafter\def\csname cvhi@ext1.ext1|det_default|audioseal_base_a0.5|chatterbox|P1\endcsname{0}
\expandafter\def\csname cvn@ext1.ext1|det_default|audioseal_base_a0.5|chatterbox|P1\endcsname{0}
\expandafter\def\csname cvd@ext1.ext1|det_default|audioseal_base_a0.5|chatterbox|P1\endcsname{300}
\expandafter\def\csname cv@ext1.ext1|det_default|audioseal_base_a0.5|chatterbox|P1+A\endcsname{0}
\expandafter\def\csname cvlo@ext1.ext1|det_default|audioseal_base_a0.5|chatterbox|P1+A\endcsname{0}
\expandafter\def\csname cvhi@ext1.ext1|det_default|audioseal_base_a0.5|chatterbox|P1+A\endcsname{0}
\expandafter\def\csname cvn@ext1.ext1|det_default|audioseal_base_a0.5|chatterbox|P1+A\endcsname{0}
\expandafter\def\csname cvd@ext1.ext1|det_default|audioseal_base_a0.5|chatterbox|P1+A\endcsname{300}
\expandafter\def\csname cv@ext1.ext1|det_default|audioseal_base_a0.5|chatterbox|P2\endcsname{0.0067}
\expandafter\def\csname cvlo@ext1.ext1|det_default|audioseal_base_a0.5|chatterbox|P2\endcsname{0}
\expandafter\def\csname cvhi@ext1.ext1|det_default|audioseal_base_a0.5|chatterbox|P2\endcsname{0.0168}
\expandafter\def\csname cvn@ext1.ext1|det_default|audioseal_base_a0.5|chatterbox|P2\endcsname{2}
\expandafter\def\csname cvd@ext1.ext1|det_default|audioseal_base_a0.5|chatterbox|P2\endcsname{300}
\expandafter\def\csname cv@ext1.ext1|det_default|audioseal_base_a0.5|chatterbox|P2+A\endcsname{0}
\expandafter\def\csname cvlo@ext1.ext1|det_default|audioseal_base_a0.5|chatterbox|P2+A\endcsname{0}
\expandafter\def\csname cvhi@ext1.ext1|det_default|audioseal_base_a0.5|chatterbox|P2+A\endcsname{0}
\expandafter\def\csname cvn@ext1.ext1|det_default|audioseal_base_a0.5|chatterbox|P2+A\endcsname{0}
\expandafter\def\csname cvd@ext1.ext1|det_default|audioseal_base_a0.5|chatterbox|P2+A\endcsname{300}
\expandafter\def\csname cv@ext1.ext1|det_default|audioseal_base_a0.5|chatterbox|P3\endcsname{0}
\expandafter\def\csname cvlo@ext1.ext1|det_default|audioseal_base_a0.5|chatterbox|P3\endcsname{0}
\expandafter\def\csname cvhi@ext1.ext1|det_default|audioseal_base_a0.5|chatterbox|P3\endcsname{0}
\expandafter\def\csname cvn@ext1.ext1|det_default|audioseal_base_a0.5|chatterbox|P3\endcsname{0}
\expandafter\def\csname cvd@ext1.ext1|det_default|audioseal_base_a0.5|chatterbox|P3\endcsname{300}
\expandafter\def\csname cv@ext1.ext1|det_default|audioseal_base_a0.5|chatterbox|P3+A\endcsname{0}
\expandafter\def\csname cvlo@ext1.ext1|det_default|audioseal_base_a0.5|chatterbox|P3+A\endcsname{0}
\expandafter\def\csname cvhi@ext1.ext1|det_default|audioseal_base_a0.5|chatterbox|P3+A\endcsname{0}
\expandafter\def\csname cvn@ext1.ext1|det_default|audioseal_base_a0.5|chatterbox|P3+A\endcsname{0}
\expandafter\def\csname cvd@ext1.ext1|det_default|audioseal_base_a0.5|chatterbox|P3+A\endcsname{300}
\expandafter\def\csname cv@ext1.ext1|det_default|audioseal_base_a0.5|chatterbox|P4a\endcsname{0}
\expandafter\def\csname cvlo@ext1.ext1|det_default|audioseal_base_a0.5|chatterbox|P4a\endcsname{0}
\expandafter\def\csname cvhi@ext1.ext1|det_default|audioseal_base_a0.5|chatterbox|P4a\endcsname{0}
\expandafter\def\csname cvn@ext1.ext1|det_default|audioseal_base_a0.5|chatterbox|P4a\endcsname{0}
\expandafter\def\csname cvd@ext1.ext1|det_default|audioseal_base_a0.5|chatterbox|P4a\endcsname{300}
\expandafter\def\csname cv@ext1.ext1|det_default|audioseal_base_a0.5|chatterbox|P4a+A\endcsname{0}
\expandafter\def\csname cvlo@ext1.ext1|det_default|audioseal_base_a0.5|chatterbox|P4a+A\endcsname{0}
\expandafter\def\csname cvhi@ext1.ext1|det_default|audioseal_base_a0.5|chatterbox|P4a+A\endcsname{0}
\expandafter\def\csname cvn@ext1.ext1|det_default|audioseal_base_a0.5|chatterbox|P4a+A\endcsname{0}
\expandafter\def\csname cvd@ext1.ext1|det_default|audioseal_base_a0.5|chatterbox|P4a+A\endcsname{300}
\expandafter\def\csname cv@ext1.ext1|det_default|audioseal_base_a0.5|chatterbox|clean\endcsname{1}
\expandafter\def\csname cvlo@ext1.ext1|det_default|audioseal_base_a0.5|chatterbox|clean\endcsname{1}
\expandafter\def\csname cvhi@ext1.ext1|det_default|audioseal_base_a0.5|chatterbox|clean\endcsname{1}
\expandafter\def\csname cvn@ext1.ext1|det_default|audioseal_base_a0.5|chatterbox|clean\endcsname{300}
\expandafter\def\csname cvd@ext1.ext1|det_default|audioseal_base_a0.5|chatterbox|clean\endcsname{300}
\expandafter\def\csname cv@ext1.ext1|det_default|audioseal_base_a0.5|cosyvoice2|C0\endcsname{1}
\expandafter\def\csname cvlo@ext1.ext1|det_default|audioseal_base_a0.5|cosyvoice2|C0\endcsname{1}
\expandafter\def\csname cvhi@ext1.ext1|det_default|audioseal_base_a0.5|cosyvoice2|C0\endcsname{1}
\expandafter\def\csname cvn@ext1.ext1|det_default|audioseal_base_a0.5|cosyvoice2|C0\endcsname{300}
\expandafter\def\csname cvd@ext1.ext1|det_default|audioseal_base_a0.5|cosyvoice2|C0\endcsname{300}
\expandafter\def\csname cv@ext1.ext1|det_default|audioseal_base_a0.5|cosyvoice2|C1b\endcsname{1}
\expandafter\def\csname cvlo@ext1.ext1|det_default|audioseal_base_a0.5|cosyvoice2|C1b\endcsname{1}
\expandafter\def\csname cvhi@ext1.ext1|det_default|audioseal_base_a0.5|cosyvoice2|C1b\endcsname{1}
\expandafter\def\csname cvn@ext1.ext1|det_default|audioseal_base_a0.5|cosyvoice2|C1b\endcsname{300}
\expandafter\def\csname cvd@ext1.ext1|det_default|audioseal_base_a0.5|cosyvoice2|C1b\endcsname{300}
\expandafter\def\csname cv@ext1.ext1|det_default|audioseal_base_a0.5|cosyvoice2|P1\endcsname{0}
\expandafter\def\csname cvlo@ext1.ext1|det_default|audioseal_base_a0.5|cosyvoice2|P1\endcsname{0}
\expandafter\def\csname cvhi@ext1.ext1|det_default|audioseal_base_a0.5|cosyvoice2|P1\endcsname{0}
\expandafter\def\csname cvn@ext1.ext1|det_default|audioseal_base_a0.5|cosyvoice2|P1\endcsname{0}
\expandafter\def\csname cvd@ext1.ext1|det_default|audioseal_base_a0.5|cosyvoice2|P1\endcsname{300}
\expandafter\def\csname cv@ext1.ext1|det_default|audioseal_base_a0.5|cosyvoice2|P1+A\endcsname{0}
\expandafter\def\csname cvlo@ext1.ext1|det_default|audioseal_base_a0.5|cosyvoice2|P1+A\endcsname{0}
\expandafter\def\csname cvhi@ext1.ext1|det_default|audioseal_base_a0.5|cosyvoice2|P1+A\endcsname{0}
\expandafter\def\csname cvn@ext1.ext1|det_default|audioseal_base_a0.5|cosyvoice2|P1+A\endcsname{0}
\expandafter\def\csname cvd@ext1.ext1|det_default|audioseal_base_a0.5|cosyvoice2|P1+A\endcsname{300}
\expandafter\def\csname cv@ext1.ext1|det_default|audioseal_base_a0.5|cosyvoice2|P2\endcsname{0}
\expandafter\def\csname cvlo@ext1.ext1|det_default|audioseal_base_a0.5|cosyvoice2|P2\endcsname{0}
\expandafter\def\csname cvhi@ext1.ext1|det_default|audioseal_base_a0.5|cosyvoice2|P2\endcsname{0}
\expandafter\def\csname cvn@ext1.ext1|det_default|audioseal_base_a0.5|cosyvoice2|P2\endcsname{0}
\expandafter\def\csname cvd@ext1.ext1|det_default|audioseal_base_a0.5|cosyvoice2|P2\endcsname{300}
\expandafter\def\csname cv@ext1.ext1|det_default|audioseal_base_a0.5|cosyvoice2|P2+A\endcsname{0}
\expandafter\def\csname cvlo@ext1.ext1|det_default|audioseal_base_a0.5|cosyvoice2|P2+A\endcsname{0}
\expandafter\def\csname cvhi@ext1.ext1|det_default|audioseal_base_a0.5|cosyvoice2|P2+A\endcsname{0}
\expandafter\def\csname cvn@ext1.ext1|det_default|audioseal_base_a0.5|cosyvoice2|P2+A\endcsname{0}
\expandafter\def\csname cvd@ext1.ext1|det_default|audioseal_base_a0.5|cosyvoice2|P2+A\endcsname{300}
\expandafter\def\csname cv@ext1.ext1|det_default|audioseal_base_a0.5|cosyvoice2|P3\endcsname{0}
\expandafter\def\csname cvlo@ext1.ext1|det_default|audioseal_base_a0.5|cosyvoice2|P3\endcsname{0}
\expandafter\def\csname cvhi@ext1.ext1|det_default|audioseal_base_a0.5|cosyvoice2|P3\endcsname{0}
\expandafter\def\csname cvn@ext1.ext1|det_default|audioseal_base_a0.5|cosyvoice2|P3\endcsname{0}
\expandafter\def\csname cvd@ext1.ext1|det_default|audioseal_base_a0.5|cosyvoice2|P3\endcsname{300}
\expandafter\def\csname cv@ext1.ext1|det_default|audioseal_base_a0.5|cosyvoice2|P3+A\endcsname{0}
\expandafter\def\csname cvlo@ext1.ext1|det_default|audioseal_base_a0.5|cosyvoice2|P3+A\endcsname{0}
\expandafter\def\csname cvhi@ext1.ext1|det_default|audioseal_base_a0.5|cosyvoice2|P3+A\endcsname{0}
\expandafter\def\csname cvn@ext1.ext1|det_default|audioseal_base_a0.5|cosyvoice2|P3+A\endcsname{0}
\expandafter\def\csname cvd@ext1.ext1|det_default|audioseal_base_a0.5|cosyvoice2|P3+A\endcsname{300}
\expandafter\def\csname cv@ext1.ext1|det_default|audioseal_base_a0.5|cosyvoice2|P4a\endcsname{0}
\expandafter\def\csname cvlo@ext1.ext1|det_default|audioseal_base_a0.5|cosyvoice2|P4a\endcsname{0}
\expandafter\def\csname cvhi@ext1.ext1|det_default|audioseal_base_a0.5|cosyvoice2|P4a\endcsname{0}
\expandafter\def\csname cvn@ext1.ext1|det_default|audioseal_base_a0.5|cosyvoice2|P4a\endcsname{0}
\expandafter\def\csname cvd@ext1.ext1|det_default|audioseal_base_a0.5|cosyvoice2|P4a\endcsname{300}
\expandafter\def\csname cv@ext1.ext1|det_default|audioseal_base_a0.5|cosyvoice2|P4a+A\endcsname{0}
\expandafter\def\csname cvlo@ext1.ext1|det_default|audioseal_base_a0.5|cosyvoice2|P4a+A\endcsname{0}
\expandafter\def\csname cvhi@ext1.ext1|det_default|audioseal_base_a0.5|cosyvoice2|P4a+A\endcsname{0}
\expandafter\def\csname cvn@ext1.ext1|det_default|audioseal_base_a0.5|cosyvoice2|P4a+A\endcsname{0}
\expandafter\def\csname cvd@ext1.ext1|det_default|audioseal_base_a0.5|cosyvoice2|P4a+A\endcsname{300}
\expandafter\def\csname cv@ext1.ext1|det_default|audioseal_base_a0.5|cosyvoice2|clean\endcsname{1}
\expandafter\def\csname cvlo@ext1.ext1|det_default|audioseal_base_a0.5|cosyvoice2|clean\endcsname{1}
\expandafter\def\csname cvhi@ext1.ext1|det_default|audioseal_base_a0.5|cosyvoice2|clean\endcsname{1}
\expandafter\def\csname cvn@ext1.ext1|det_default|audioseal_base_a0.5|cosyvoice2|clean\endcsname{300}
\expandafter\def\csname cvd@ext1.ext1|det_default|audioseal_base_a0.5|cosyvoice2|clean\endcsname{300}
\expandafter\def\csname cv@ext1.ext1|det_default|audioseal_base_a0.5|f5tts|C0\endcsname{1}
\expandafter\def\csname cvlo@ext1.ext1|det_default|audioseal_base_a0.5|f5tts|C0\endcsname{1}
\expandafter\def\csname cvhi@ext1.ext1|det_default|audioseal_base_a0.5|f5tts|C0\endcsname{1}
\expandafter\def\csname cvn@ext1.ext1|det_default|audioseal_base_a0.5|f5tts|C0\endcsname{298}
\expandafter\def\csname cvd@ext1.ext1|det_default|audioseal_base_a0.5|f5tts|C0\endcsname{298}
\expandafter\def\csname cv@ext1.ext1|det_default|audioseal_base_a0.5|f5tts|C1b\endcsname{1}
\expandafter\def\csname cvlo@ext1.ext1|det_default|audioseal_base_a0.5|f5tts|C1b\endcsname{1}
\expandafter\def\csname cvhi@ext1.ext1|det_default|audioseal_base_a0.5|f5tts|C1b\endcsname{1}
\expandafter\def\csname cvn@ext1.ext1|det_default|audioseal_base_a0.5|f5tts|C1b\endcsname{298}
\expandafter\def\csname cvd@ext1.ext1|det_default|audioseal_base_a0.5|f5tts|C1b\endcsname{298}
\expandafter\def\csname cv@ext1.ext1|det_default|audioseal_base_a0.5|f5tts|P1\endcsname{0.0034}
\expandafter\def\csname cvlo@ext1.ext1|det_default|audioseal_base_a0.5|f5tts|P1\endcsname{0}
\expandafter\def\csname cvhi@ext1.ext1|det_default|audioseal_base_a0.5|f5tts|P1\endcsname{0.0102}
\expandafter\def\csname cvn@ext1.ext1|det_default|audioseal_base_a0.5|f5tts|P1\endcsname{1}
\expandafter\def\csname cvd@ext1.ext1|det_default|audioseal_base_a0.5|f5tts|P1\endcsname{298}
\expandafter\def\csname cv@ext1.ext1|det_default|audioseal_base_a0.5|f5tts|P1+A\endcsname{0}
\expandafter\def\csname cvlo@ext1.ext1|det_default|audioseal_base_a0.5|f5tts|P1+A\endcsname{0}
\expandafter\def\csname cvhi@ext1.ext1|det_default|audioseal_base_a0.5|f5tts|P1+A\endcsname{0}
\expandafter\def\csname cvn@ext1.ext1|det_default|audioseal_base_a0.5|f5tts|P1+A\endcsname{0}
\expandafter\def\csname cvd@ext1.ext1|det_default|audioseal_base_a0.5|f5tts|P1+A\endcsname{298}
\expandafter\def\csname cv@ext1.ext1|det_default|audioseal_base_a0.5|f5tts|P2\endcsname{0.0101}
\expandafter\def\csname cvlo@ext1.ext1|det_default|audioseal_base_a0.5|f5tts|P2\endcsname{0}
\expandafter\def\csname cvhi@ext1.ext1|det_default|audioseal_base_a0.5|f5tts|P2\endcsname{0.0234}
\expandafter\def\csname cvn@ext1.ext1|det_default|audioseal_base_a0.5|f5tts|P2\endcsname{3}
\expandafter\def\csname cvd@ext1.ext1|det_default|audioseal_base_a0.5|f5tts|P2\endcsname{298}
\expandafter\def\csname cv@ext1.ext1|det_default|audioseal_base_a0.5|f5tts|P2+A\endcsname{0}
\expandafter\def\csname cvlo@ext1.ext1|det_default|audioseal_base_a0.5|f5tts|P2+A\endcsname{0}
\expandafter\def\csname cvhi@ext1.ext1|det_default|audioseal_base_a0.5|f5tts|P2+A\endcsname{0}
\expandafter\def\csname cvn@ext1.ext1|det_default|audioseal_base_a0.5|f5tts|P2+A\endcsname{0}
\expandafter\def\csname cvd@ext1.ext1|det_default|audioseal_base_a0.5|f5tts|P2+A\endcsname{298}
\expandafter\def\csname cv@ext1.ext1|det_default|audioseal_base_a0.5|f5tts|P3\endcsname{0}
\expandafter\def\csname cvlo@ext1.ext1|det_default|audioseal_base_a0.5|f5tts|P3\endcsname{0}
\expandafter\def\csname cvhi@ext1.ext1|det_default|audioseal_base_a0.5|f5tts|P3\endcsname{0}
\expandafter\def\csname cvn@ext1.ext1|det_default|audioseal_base_a0.5|f5tts|P3\endcsname{0}
\expandafter\def\csname cvd@ext1.ext1|det_default|audioseal_base_a0.5|f5tts|P3\endcsname{298}
\expandafter\def\csname cv@ext1.ext1|det_default|audioseal_base_a0.5|f5tts|P3+A\endcsname{0}
\expandafter\def\csname cvlo@ext1.ext1|det_default|audioseal_base_a0.5|f5tts|P3+A\endcsname{0}
\expandafter\def\csname cvhi@ext1.ext1|det_default|audioseal_base_a0.5|f5tts|P3+A\endcsname{0}
\expandafter\def\csname cvn@ext1.ext1|det_default|audioseal_base_a0.5|f5tts|P3+A\endcsname{0}
\expandafter\def\csname cvd@ext1.ext1|det_default|audioseal_base_a0.5|f5tts|P3+A\endcsname{298}
\expandafter\def\csname cv@ext1.ext1|det_default|audioseal_base_a0.5|f5tts|P4a\endcsname{0}
\expandafter\def\csname cvlo@ext1.ext1|det_default|audioseal_base_a0.5|f5tts|P4a\endcsname{0}
\expandafter\def\csname cvhi@ext1.ext1|det_default|audioseal_base_a0.5|f5tts|P4a\endcsname{0}
\expandafter\def\csname cvn@ext1.ext1|det_default|audioseal_base_a0.5|f5tts|P4a\endcsname{0}
\expandafter\def\csname cvd@ext1.ext1|det_default|audioseal_base_a0.5|f5tts|P4a\endcsname{298}
\expandafter\def\csname cv@ext1.ext1|det_default|audioseal_base_a0.5|f5tts|P4a+A\endcsname{0}
\expandafter\def\csname cvlo@ext1.ext1|det_default|audioseal_base_a0.5|f5tts|P4a+A\endcsname{0}
\expandafter\def\csname cvhi@ext1.ext1|det_default|audioseal_base_a0.5|f5tts|P4a+A\endcsname{0}
\expandafter\def\csname cvn@ext1.ext1|det_default|audioseal_base_a0.5|f5tts|P4a+A\endcsname{0}
\expandafter\def\csname cvd@ext1.ext1|det_default|audioseal_base_a0.5|f5tts|P4a+A\endcsname{298}
\expandafter\def\csname cv@ext1.ext1|det_default|audioseal_base_a0.5|f5tts|clean\endcsname{1}
\expandafter\def\csname cvlo@ext1.ext1|det_default|audioseal_base_a0.5|f5tts|clean\endcsname{1}
\expandafter\def\csname cvhi@ext1.ext1|det_default|audioseal_base_a0.5|f5tts|clean\endcsname{1}
\expandafter\def\csname cvn@ext1.ext1|det_default|audioseal_base_a0.5|f5tts|clean\endcsname{298}
\expandafter\def\csname cvd@ext1.ext1|det_default|audioseal_base_a0.5|f5tts|clean\endcsname{298}
\expandafter\def\csname cv@ext1.ext1|det_default|audioseal_base|chatterbox|C0\endcsname{1}
\expandafter\def\csname cvlo@ext1.ext1|det_default|audioseal_base|chatterbox|C0\endcsname{1}
\expandafter\def\csname cvhi@ext1.ext1|det_default|audioseal_base|chatterbox|C0\endcsname{1}
\expandafter\def\csname cvn@ext1.ext1|det_default|audioseal_base|chatterbox|C0\endcsname{300}
\expandafter\def\csname cvd@ext1.ext1|det_default|audioseal_base|chatterbox|C0\endcsname{300}
\expandafter\def\csname cv@ext1.ext1|det_default|audioseal_base|chatterbox|C1b\endcsname{1}
\expandafter\def\csname cvlo@ext1.ext1|det_default|audioseal_base|chatterbox|C1b\endcsname{1}
\expandafter\def\csname cvhi@ext1.ext1|det_default|audioseal_base|chatterbox|C1b\endcsname{1}
\expandafter\def\csname cvn@ext1.ext1|det_default|audioseal_base|chatterbox|C1b\endcsname{300}
\expandafter\def\csname cvd@ext1.ext1|det_default|audioseal_base|chatterbox|C1b\endcsname{300}
\expandafter\def\csname cv@ext1.ext1|det_default|audioseal_base|chatterbox|P1\endcsname{0.0267}
\expandafter\def\csname cvlo@ext1.ext1|det_default|audioseal_base|chatterbox|P1\endcsname{0.01}
\expandafter\def\csname cvhi@ext1.ext1|det_default|audioseal_base|chatterbox|P1\endcsname{0.047}
\expandafter\def\csname cvn@ext1.ext1|det_default|audioseal_base|chatterbox|P1\endcsname{8}
\expandafter\def\csname cvd@ext1.ext1|det_default|audioseal_base|chatterbox|P1\endcsname{300}
\expandafter\def\csname cv@ext1.ext1|det_default|audioseal_base|chatterbox|P1+A\endcsname{0}
\expandafter\def\csname cvlo@ext1.ext1|det_default|audioseal_base|chatterbox|P1+A\endcsname{0}
\expandafter\def\csname cvhi@ext1.ext1|det_default|audioseal_base|chatterbox|P1+A\endcsname{0}
\expandafter\def\csname cvn@ext1.ext1|det_default|audioseal_base|chatterbox|P1+A\endcsname{0}
\expandafter\def\csname cvd@ext1.ext1|det_default|audioseal_base|chatterbox|P1+A\endcsname{300}
\expandafter\def\csname cv@ext1.ext1|det_default|audioseal_base|chatterbox|P2\endcsname{0.147}
\expandafter\def\csname cvlo@ext1.ext1|det_default|audioseal_base|chatterbox|P2\endcsname{0.107}
\expandafter\def\csname cvhi@ext1.ext1|det_default|audioseal_base|chatterbox|P2\endcsname{0.188}
\expandafter\def\csname cvn@ext1.ext1|det_default|audioseal_base|chatterbox|P2\endcsname{44}
\expandafter\def\csname cvd@ext1.ext1|det_default|audioseal_base|chatterbox|P2\endcsname{300}
\expandafter\def\csname cv@ext1.ext1|det_default|audioseal_base|chatterbox|P2+A\endcsname{0}
\expandafter\def\csname cvlo@ext1.ext1|det_default|audioseal_base|chatterbox|P2+A\endcsname{0}
\expandafter\def\csname cvhi@ext1.ext1|det_default|audioseal_base|chatterbox|P2+A\endcsname{0}
\expandafter\def\csname cvn@ext1.ext1|det_default|audioseal_base|chatterbox|P2+A\endcsname{0}
\expandafter\def\csname cvd@ext1.ext1|det_default|audioseal_base|chatterbox|P2+A\endcsname{300}
\expandafter\def\csname cv@ext1.ext1|det_default|audioseal_base|chatterbox|P3\endcsname{0.0367}
\expandafter\def\csname cvlo@ext1.ext1|det_default|audioseal_base|chatterbox|P3\endcsname{0.0167}
\expandafter\def\csname cvhi@ext1.ext1|det_default|audioseal_base|chatterbox|P3\endcsname{0.0572}
\expandafter\def\csname cvn@ext1.ext1|det_default|audioseal_base|chatterbox|P3\endcsname{11}
\expandafter\def\csname cvd@ext1.ext1|det_default|audioseal_base|chatterbox|P3\endcsname{300}
\expandafter\def\csname cv@ext1.ext1|det_default|audioseal_base|chatterbox|P3+A\endcsname{0}
\expandafter\def\csname cvlo@ext1.ext1|det_default|audioseal_base|chatterbox|P3+A\endcsname{0}
\expandafter\def\csname cvhi@ext1.ext1|det_default|audioseal_base|chatterbox|P3+A\endcsname{0}
\expandafter\def\csname cvn@ext1.ext1|det_default|audioseal_base|chatterbox|P3+A\endcsname{0}
\expandafter\def\csname cvd@ext1.ext1|det_default|audioseal_base|chatterbox|P3+A\endcsname{300}
\expandafter\def\csname cv@ext1.ext1|det_default|audioseal_base|chatterbox|P4a\endcsname{0}
\expandafter\def\csname cvlo@ext1.ext1|det_default|audioseal_base|chatterbox|P4a\endcsname{0}
\expandafter\def\csname cvhi@ext1.ext1|det_default|audioseal_base|chatterbox|P4a\endcsname{0}
\expandafter\def\csname cvn@ext1.ext1|det_default|audioseal_base|chatterbox|P4a\endcsname{0}
\expandafter\def\csname cvd@ext1.ext1|det_default|audioseal_base|chatterbox|P4a\endcsname{300}
\expandafter\def\csname cv@ext1.ext1|det_default|audioseal_base|chatterbox|P4a+A\endcsname{0}
\expandafter\def\csname cvlo@ext1.ext1|det_default|audioseal_base|chatterbox|P4a+A\endcsname{0}
\expandafter\def\csname cvhi@ext1.ext1|det_default|audioseal_base|chatterbox|P4a+A\endcsname{0}
\expandafter\def\csname cvn@ext1.ext1|det_default|audioseal_base|chatterbox|P4a+A\endcsname{0}
\expandafter\def\csname cvd@ext1.ext1|det_default|audioseal_base|chatterbox|P4a+A\endcsname{300}
\expandafter\def\csname cv@ext1.ext1|det_default|audioseal_base|chatterbox|clean\endcsname{1}
\expandafter\def\csname cvlo@ext1.ext1|det_default|audioseal_base|chatterbox|clean\endcsname{1}
\expandafter\def\csname cvhi@ext1.ext1|det_default|audioseal_base|chatterbox|clean\endcsname{1}
\expandafter\def\csname cvn@ext1.ext1|det_default|audioseal_base|chatterbox|clean\endcsname{300}
\expandafter\def\csname cvd@ext1.ext1|det_default|audioseal_base|chatterbox|clean\endcsname{300}
\expandafter\def\csname cv@ext1.ext1|det_default|audioseal_base|cosyvoice2|C0\endcsname{1}
\expandafter\def\csname cvlo@ext1.ext1|det_default|audioseal_base|cosyvoice2|C0\endcsname{1}
\expandafter\def\csname cvhi@ext1.ext1|det_default|audioseal_base|cosyvoice2|C0\endcsname{1}
\expandafter\def\csname cvn@ext1.ext1|det_default|audioseal_base|cosyvoice2|C0\endcsname{300}
\expandafter\def\csname cvd@ext1.ext1|det_default|audioseal_base|cosyvoice2|C0\endcsname{300}
\expandafter\def\csname cv@ext1.ext1|det_default|audioseal_base|cosyvoice2|C1b\endcsname{1}
\expandafter\def\csname cvlo@ext1.ext1|det_default|audioseal_base|cosyvoice2|C1b\endcsname{1}
\expandafter\def\csname cvhi@ext1.ext1|det_default|audioseal_base|cosyvoice2|C1b\endcsname{1}
\expandafter\def\csname cvn@ext1.ext1|det_default|audioseal_base|cosyvoice2|C1b\endcsname{300}
\expandafter\def\csname cvd@ext1.ext1|det_default|audioseal_base|cosyvoice2|C1b\endcsname{300}
\expandafter\def\csname cv@ext1.ext1|det_default|audioseal_base|cosyvoice2|P1\endcsname{0.05}
\expandafter\def\csname cvlo@ext1.ext1|det_default|audioseal_base|cosyvoice2|P1\endcsname{0.0268}
\expandafter\def\csname cvhi@ext1.ext1|det_default|audioseal_base|cosyvoice2|P1\endcsname{0.0759}
\expandafter\def\csname cvn@ext1.ext1|det_default|audioseal_base|cosyvoice2|P1\endcsname{15}
\expandafter\def\csname cvd@ext1.ext1|det_default|audioseal_base|cosyvoice2|P1\endcsname{300}
\expandafter\def\csname cv@ext1.ext1|det_default|audioseal_base|cosyvoice2|P1+A\endcsname{0}
\expandafter\def\csname cvlo@ext1.ext1|det_default|audioseal_base|cosyvoice2|P1+A\endcsname{0}
\expandafter\def\csname cvhi@ext1.ext1|det_default|audioseal_base|cosyvoice2|P1+A\endcsname{0}
\expandafter\def\csname cvn@ext1.ext1|det_default|audioseal_base|cosyvoice2|P1+A\endcsname{0}
\expandafter\def\csname cvd@ext1.ext1|det_default|audioseal_base|cosyvoice2|P1+A\endcsname{300}
\expandafter\def\csname cv@ext1.ext1|det_default|audioseal_base|cosyvoice2|P2\endcsname{0.317}
\expandafter\def\csname cvlo@ext1.ext1|det_default|audioseal_base|cosyvoice2|P2\endcsname{0.257}
\expandafter\def\csname cvhi@ext1.ext1|det_default|audioseal_base|cosyvoice2|P2\endcsname{0.378}
\expandafter\def\csname cvn@ext1.ext1|det_default|audioseal_base|cosyvoice2|P2\endcsname{95}
\expandafter\def\csname cvd@ext1.ext1|det_default|audioseal_base|cosyvoice2|P2\endcsname{300}
\expandafter\def\csname cv@ext1.ext1|det_default|audioseal_base|cosyvoice2|P2+A\endcsname{0}
\expandafter\def\csname cvlo@ext1.ext1|det_default|audioseal_base|cosyvoice2|P2+A\endcsname{0}
\expandafter\def\csname cvhi@ext1.ext1|det_default|audioseal_base|cosyvoice2|P2+A\endcsname{0}
\expandafter\def\csname cvn@ext1.ext1|det_default|audioseal_base|cosyvoice2|P2+A\endcsname{0}
\expandafter\def\csname cvd@ext1.ext1|det_default|audioseal_base|cosyvoice2|P2+A\endcsname{300}
\expandafter\def\csname cv@ext1.ext1|det_default|audioseal_base|cosyvoice2|P3\endcsname{0.0733}
\expandafter\def\csname cvlo@ext1.ext1|det_default|audioseal_base|cosyvoice2|P3\endcsname{0.0464}
\expandafter\def\csname cvhi@ext1.ext1|det_default|audioseal_base|cosyvoice2|P3\endcsname{0.104}
\expandafter\def\csname cvn@ext1.ext1|det_default|audioseal_base|cosyvoice2|P3\endcsname{22}
\expandafter\def\csname cvd@ext1.ext1|det_default|audioseal_base|cosyvoice2|P3\endcsname{300}
\expandafter\def\csname cv@ext1.ext1|det_default|audioseal_base|cosyvoice2|P3+A\endcsname{0}
\expandafter\def\csname cvlo@ext1.ext1|det_default|audioseal_base|cosyvoice2|P3+A\endcsname{0}
\expandafter\def\csname cvhi@ext1.ext1|det_default|audioseal_base|cosyvoice2|P3+A\endcsname{0}
\expandafter\def\csname cvn@ext1.ext1|det_default|audioseal_base|cosyvoice2|P3+A\endcsname{0}
\expandafter\def\csname cvd@ext1.ext1|det_default|audioseal_base|cosyvoice2|P3+A\endcsname{300}
\expandafter\def\csname cv@ext1.ext1|det_default|audioseal_base|cosyvoice2|P4a\endcsname{0}
\expandafter\def\csname cvlo@ext1.ext1|det_default|audioseal_base|cosyvoice2|P4a\endcsname{0}
\expandafter\def\csname cvhi@ext1.ext1|det_default|audioseal_base|cosyvoice2|P4a\endcsname{0}
\expandafter\def\csname cvn@ext1.ext1|det_default|audioseal_base|cosyvoice2|P4a\endcsname{0}
\expandafter\def\csname cvd@ext1.ext1|det_default|audioseal_base|cosyvoice2|P4a\endcsname{300}
\expandafter\def\csname cv@ext1.ext1|det_default|audioseal_base|cosyvoice2|P4a+A\endcsname{0}
\expandafter\def\csname cvlo@ext1.ext1|det_default|audioseal_base|cosyvoice2|P4a+A\endcsname{0}
\expandafter\def\csname cvhi@ext1.ext1|det_default|audioseal_base|cosyvoice2|P4a+A\endcsname{0}
\expandafter\def\csname cvn@ext1.ext1|det_default|audioseal_base|cosyvoice2|P4a+A\endcsname{0}
\expandafter\def\csname cvd@ext1.ext1|det_default|audioseal_base|cosyvoice2|P4a+A\endcsname{300}
\expandafter\def\csname cv@ext1.ext1|det_default|audioseal_base|cosyvoice2|clean\endcsname{1}
\expandafter\def\csname cvlo@ext1.ext1|det_default|audioseal_base|cosyvoice2|clean\endcsname{1}
\expandafter\def\csname cvhi@ext1.ext1|det_default|audioseal_base|cosyvoice2|clean\endcsname{1}
\expandafter\def\csname cvn@ext1.ext1|det_default|audioseal_base|cosyvoice2|clean\endcsname{300}
\expandafter\def\csname cvd@ext1.ext1|det_default|audioseal_base|cosyvoice2|clean\endcsname{300}
\expandafter\def\csname cv@ext1.ext1|det_default|audioseal_base|f5tts|C0\endcsname{1}
\expandafter\def\csname cvlo@ext1.ext1|det_default|audioseal_base|f5tts|C0\endcsname{1}
\expandafter\def\csname cvhi@ext1.ext1|det_default|audioseal_base|f5tts|C0\endcsname{1}
\expandafter\def\csname cvn@ext1.ext1|det_default|audioseal_base|f5tts|C0\endcsname{298}
\expandafter\def\csname cvd@ext1.ext1|det_default|audioseal_base|f5tts|C0\endcsname{298}
\expandafter\def\csname cv@ext1.ext1|det_default|audioseal_base|f5tts|C1b\endcsname{1}
\expandafter\def\csname cvlo@ext1.ext1|det_default|audioseal_base|f5tts|C1b\endcsname{1}
\expandafter\def\csname cvhi@ext1.ext1|det_default|audioseal_base|f5tts|C1b\endcsname{1}
\expandafter\def\csname cvn@ext1.ext1|det_default|audioseal_base|f5tts|C1b\endcsname{298}
\expandafter\def\csname cvd@ext1.ext1|det_default|audioseal_base|f5tts|C1b\endcsname{298}
\expandafter\def\csname cv@ext1.ext1|det_default|audioseal_base|f5tts|P1\endcsname{0.0436}
\expandafter\def\csname cvlo@ext1.ext1|det_default|audioseal_base|f5tts|P1\endcsname{0.0203}
\expandafter\def\csname cvhi@ext1.ext1|det_default|audioseal_base|f5tts|P1\endcsname{0.07}
\expandafter\def\csname cvn@ext1.ext1|det_default|audioseal_base|f5tts|P1\endcsname{13}
\expandafter\def\csname cvd@ext1.ext1|det_default|audioseal_base|f5tts|P1\endcsname{298}
\expandafter\def\csname cv@ext1.ext1|det_default|audioseal_base|f5tts|P1+A\endcsname{0}
\expandafter\def\csname cvlo@ext1.ext1|det_default|audioseal_base|f5tts|P1+A\endcsname{0}
\expandafter\def\csname cvhi@ext1.ext1|det_default|audioseal_base|f5tts|P1+A\endcsname{0}
\expandafter\def\csname cvn@ext1.ext1|det_default|audioseal_base|f5tts|P1+A\endcsname{0}
\expandafter\def\csname cvd@ext1.ext1|det_default|audioseal_base|f5tts|P1+A\endcsname{298}
\expandafter\def\csname cv@ext1.ext1|det_default|audioseal_base|f5tts|P2\endcsname{0.0872}
\expandafter\def\csname cvlo@ext1.ext1|det_default|audioseal_base|f5tts|P2\endcsname{0.0574}
\expandafter\def\csname cvhi@ext1.ext1|det_default|audioseal_base|f5tts|P2\endcsname{0.12}
\expandafter\def\csname cvn@ext1.ext1|det_default|audioseal_base|f5tts|P2\endcsname{26}
\expandafter\def\csname cvd@ext1.ext1|det_default|audioseal_base|f5tts|P2\endcsname{298}
\expandafter\def\csname cv@ext1.ext1|det_default|audioseal_base|f5tts|P2+A\endcsname{0.0034}
\expandafter\def\csname cvlo@ext1.ext1|det_default|audioseal_base|f5tts|P2+A\endcsname{0}
\expandafter\def\csname cvhi@ext1.ext1|det_default|audioseal_base|f5tts|P2+A\endcsname{0.0102}
\expandafter\def\csname cvn@ext1.ext1|det_default|audioseal_base|f5tts|P2+A\endcsname{1}
\expandafter\def\csname cvd@ext1.ext1|det_default|audioseal_base|f5tts|P2+A\endcsname{298}
\expandafter\def\csname cv@ext1.ext1|det_default|audioseal_base|f5tts|P3\endcsname{0.0201}
\expandafter\def\csname cvlo@ext1.ext1|det_default|audioseal_base|f5tts|P3\endcsname{0.0068}
\expandafter\def\csname cvhi@ext1.ext1|det_default|audioseal_base|f5tts|P3\endcsname{0.0369}
\expandafter\def\csname cvn@ext1.ext1|det_default|audioseal_base|f5tts|P3\endcsname{6}
\expandafter\def\csname cvd@ext1.ext1|det_default|audioseal_base|f5tts|P3\endcsname{298}
\expandafter\def\csname cv@ext1.ext1|det_default|audioseal_base|f5tts|P3+A\endcsname{0}
\expandafter\def\csname cvlo@ext1.ext1|det_default|audioseal_base|f5tts|P3+A\endcsname{0}
\expandafter\def\csname cvhi@ext1.ext1|det_default|audioseal_base|f5tts|P3+A\endcsname{0}
\expandafter\def\csname cvn@ext1.ext1|det_default|audioseal_base|f5tts|P3+A\endcsname{0}
\expandafter\def\csname cvd@ext1.ext1|det_default|audioseal_base|f5tts|P3+A\endcsname{298}
\expandafter\def\csname cv@ext1.ext1|det_default|audioseal_base|f5tts|P4a\endcsname{0.0034}
\expandafter\def\csname cvlo@ext1.ext1|det_default|audioseal_base|f5tts|P4a\endcsname{0}
\expandafter\def\csname cvhi@ext1.ext1|det_default|audioseal_base|f5tts|P4a\endcsname{0.0102}
\expandafter\def\csname cvn@ext1.ext1|det_default|audioseal_base|f5tts|P4a\endcsname{1}
\expandafter\def\csname cvd@ext1.ext1|det_default|audioseal_base|f5tts|P4a\endcsname{298}
\expandafter\def\csname cv@ext1.ext1|det_default|audioseal_base|f5tts|P4a+A\endcsname{0}
\expandafter\def\csname cvlo@ext1.ext1|det_default|audioseal_base|f5tts|P4a+A\endcsname{0}
\expandafter\def\csname cvhi@ext1.ext1|det_default|audioseal_base|f5tts|P4a+A\endcsname{0}
\expandafter\def\csname cvn@ext1.ext1|det_default|audioseal_base|f5tts|P4a+A\endcsname{0}
\expandafter\def\csname cvd@ext1.ext1|det_default|audioseal_base|f5tts|P4a+A\endcsname{298}
\expandafter\def\csname cv@ext1.ext1|det_default|audioseal_base|f5tts|clean\endcsname{1}
\expandafter\def\csname cvlo@ext1.ext1|det_default|audioseal_base|f5tts|clean\endcsname{1}
\expandafter\def\csname cvhi@ext1.ext1|det_default|audioseal_base|f5tts|clean\endcsname{1}
\expandafter\def\csname cvn@ext1.ext1|det_default|audioseal_base|f5tts|clean\endcsname{298}
\expandafter\def\csname cvd@ext1.ext1|det_default|audioseal_base|f5tts|clean\endcsname{298}
\expandafter\def\csname cv@ext1.ext1|det_default|audioseal_streaming_a0.5|chatterbox|C0\endcsname{1}
\expandafter\def\csname cvlo@ext1.ext1|det_default|audioseal_streaming_a0.5|chatterbox|C0\endcsname{1}
\expandafter\def\csname cvhi@ext1.ext1|det_default|audioseal_streaming_a0.5|chatterbox|C0\endcsname{1}
\expandafter\def\csname cvn@ext1.ext1|det_default|audioseal_streaming_a0.5|chatterbox|C0\endcsname{300}
\expandafter\def\csname cvd@ext1.ext1|det_default|audioseal_streaming_a0.5|chatterbox|C0\endcsname{300}
\expandafter\def\csname cv@ext1.ext1|det_default|audioseal_streaming_a0.5|chatterbox|C1b\endcsname{0}
\expandafter\def\csname cvlo@ext1.ext1|det_default|audioseal_streaming_a0.5|chatterbox|C1b\endcsname{0}
\expandafter\def\csname cvhi@ext1.ext1|det_default|audioseal_streaming_a0.5|chatterbox|C1b\endcsname{0}
\expandafter\def\csname cvn@ext1.ext1|det_default|audioseal_streaming_a0.5|chatterbox|C1b\endcsname{0}
\expandafter\def\csname cvd@ext1.ext1|det_default|audioseal_streaming_a0.5|chatterbox|C1b\endcsname{300}
\expandafter\def\csname cv@ext1.ext1|det_default|audioseal_streaming_a0.5|chatterbox|P1\endcsname{0}
\expandafter\def\csname cvlo@ext1.ext1|det_default|audioseal_streaming_a0.5|chatterbox|P1\endcsname{0}
\expandafter\def\csname cvhi@ext1.ext1|det_default|audioseal_streaming_a0.5|chatterbox|P1\endcsname{0}
\expandafter\def\csname cvn@ext1.ext1|det_default|audioseal_streaming_a0.5|chatterbox|P1\endcsname{0}
\expandafter\def\csname cvd@ext1.ext1|det_default|audioseal_streaming_a0.5|chatterbox|P1\endcsname{300}
\expandafter\def\csname cv@ext1.ext1|det_default|audioseal_streaming_a0.5|chatterbox|P1+A\endcsname{0}
\expandafter\def\csname cvlo@ext1.ext1|det_default|audioseal_streaming_a0.5|chatterbox|P1+A\endcsname{0}
\expandafter\def\csname cvhi@ext1.ext1|det_default|audioseal_streaming_a0.5|chatterbox|P1+A\endcsname{0}
\expandafter\def\csname cvn@ext1.ext1|det_default|audioseal_streaming_a0.5|chatterbox|P1+A\endcsname{0}
\expandafter\def\csname cvd@ext1.ext1|det_default|audioseal_streaming_a0.5|chatterbox|P1+A\endcsname{300}
\expandafter\def\csname cv@ext1.ext1|det_default|audioseal_streaming_a0.5|chatterbox|P2\endcsname{0.48}
\expandafter\def\csname cvlo@ext1.ext1|det_default|audioseal_streaming_a0.5|chatterbox|P2\endcsname{0.412}
\expandafter\def\csname cvhi@ext1.ext1|det_default|audioseal_streaming_a0.5|chatterbox|P2\endcsname{0.546}
\expandafter\def\csname cvn@ext1.ext1|det_default|audioseal_streaming_a0.5|chatterbox|P2\endcsname{144}
\expandafter\def\csname cvd@ext1.ext1|det_default|audioseal_streaming_a0.5|chatterbox|P2\endcsname{300}
\expandafter\def\csname cv@ext1.ext1|det_default|audioseal_streaming_a0.5|chatterbox|P2+A\endcsname{0}
\expandafter\def\csname cvlo@ext1.ext1|det_default|audioseal_streaming_a0.5|chatterbox|P2+A\endcsname{0}
\expandafter\def\csname cvhi@ext1.ext1|det_default|audioseal_streaming_a0.5|chatterbox|P2+A\endcsname{0}
\expandafter\def\csname cvn@ext1.ext1|det_default|audioseal_streaming_a0.5|chatterbox|P2+A\endcsname{0}
\expandafter\def\csname cvd@ext1.ext1|det_default|audioseal_streaming_a0.5|chatterbox|P2+A\endcsname{300}
\expandafter\def\csname cv@ext1.ext1|det_default|audioseal_streaming_a0.5|chatterbox|P3\endcsname{0}
\expandafter\def\csname cvlo@ext1.ext1|det_default|audioseal_streaming_a0.5|chatterbox|P3\endcsname{0}
\expandafter\def\csname cvhi@ext1.ext1|det_default|audioseal_streaming_a0.5|chatterbox|P3\endcsname{0}
\expandafter\def\csname cvn@ext1.ext1|det_default|audioseal_streaming_a0.5|chatterbox|P3\endcsname{0}
\expandafter\def\csname cvd@ext1.ext1|det_default|audioseal_streaming_a0.5|chatterbox|P3\endcsname{300}
\expandafter\def\csname cv@ext1.ext1|det_default|audioseal_streaming_a0.5|chatterbox|P3+A\endcsname{0}
\expandafter\def\csname cvlo@ext1.ext1|det_default|audioseal_streaming_a0.5|chatterbox|P3+A\endcsname{0}
\expandafter\def\csname cvhi@ext1.ext1|det_default|audioseal_streaming_a0.5|chatterbox|P3+A\endcsname{0}
\expandafter\def\csname cvn@ext1.ext1|det_default|audioseal_streaming_a0.5|chatterbox|P3+A\endcsname{0}
\expandafter\def\csname cvd@ext1.ext1|det_default|audioseal_streaming_a0.5|chatterbox|P3+A\endcsname{300}
\expandafter\def\csname cv@ext1.ext1|det_default|audioseal_streaming_a0.5|chatterbox|P4a\endcsname{0}
\expandafter\def\csname cvlo@ext1.ext1|det_default|audioseal_streaming_a0.5|chatterbox|P4a\endcsname{0}
\expandafter\def\csname cvhi@ext1.ext1|det_default|audioseal_streaming_a0.5|chatterbox|P4a\endcsname{0}
\expandafter\def\csname cvn@ext1.ext1|det_default|audioseal_streaming_a0.5|chatterbox|P4a\endcsname{0}
\expandafter\def\csname cvd@ext1.ext1|det_default|audioseal_streaming_a0.5|chatterbox|P4a\endcsname{300}
\expandafter\def\csname cv@ext1.ext1|det_default|audioseal_streaming_a0.5|chatterbox|P4a+A\endcsname{0}
\expandafter\def\csname cvlo@ext1.ext1|det_default|audioseal_streaming_a0.5|chatterbox|P4a+A\endcsname{0}
\expandafter\def\csname cvhi@ext1.ext1|det_default|audioseal_streaming_a0.5|chatterbox|P4a+A\endcsname{0}
\expandafter\def\csname cvn@ext1.ext1|det_default|audioseal_streaming_a0.5|chatterbox|P4a+A\endcsname{0}
\expandafter\def\csname cvd@ext1.ext1|det_default|audioseal_streaming_a0.5|chatterbox|P4a+A\endcsname{300}
\expandafter\def\csname cv@ext1.ext1|det_default|audioseal_streaming_a0.5|chatterbox|clean\endcsname{1}
\expandafter\def\csname cvlo@ext1.ext1|det_default|audioseal_streaming_a0.5|chatterbox|clean\endcsname{1}
\expandafter\def\csname cvhi@ext1.ext1|det_default|audioseal_streaming_a0.5|chatterbox|clean\endcsname{1}
\expandafter\def\csname cvn@ext1.ext1|det_default|audioseal_streaming_a0.5|chatterbox|clean\endcsname{300}
\expandafter\def\csname cvd@ext1.ext1|det_default|audioseal_streaming_a0.5|chatterbox|clean\endcsname{300}
\expandafter\def\csname cv@ext1.ext1|det_default|audioseal_streaming_a0.5|cosyvoice2|C0\endcsname{1}
\expandafter\def\csname cvlo@ext1.ext1|det_default|audioseal_streaming_a0.5|cosyvoice2|C0\endcsname{1}
\expandafter\def\csname cvhi@ext1.ext1|det_default|audioseal_streaming_a0.5|cosyvoice2|C0\endcsname{1}
\expandafter\def\csname cvn@ext1.ext1|det_default|audioseal_streaming_a0.5|cosyvoice2|C0\endcsname{300}
\expandafter\def\csname cvd@ext1.ext1|det_default|audioseal_streaming_a0.5|cosyvoice2|C0\endcsname{300}
\expandafter\def\csname cv@ext1.ext1|det_default|audioseal_streaming_a0.5|cosyvoice2|C1b\endcsname{0}
\expandafter\def\csname cvlo@ext1.ext1|det_default|audioseal_streaming_a0.5|cosyvoice2|C1b\endcsname{0}
\expandafter\def\csname cvhi@ext1.ext1|det_default|audioseal_streaming_a0.5|cosyvoice2|C1b\endcsname{0}
\expandafter\def\csname cvn@ext1.ext1|det_default|audioseal_streaming_a0.5|cosyvoice2|C1b\endcsname{0}
\expandafter\def\csname cvd@ext1.ext1|det_default|audioseal_streaming_a0.5|cosyvoice2|C1b\endcsname{300}
\expandafter\def\csname cv@ext1.ext1|det_default|audioseal_streaming_a0.5|cosyvoice2|P1\endcsname{0}
\expandafter\def\csname cvlo@ext1.ext1|det_default|audioseal_streaming_a0.5|cosyvoice2|P1\endcsname{0}
\expandafter\def\csname cvhi@ext1.ext1|det_default|audioseal_streaming_a0.5|cosyvoice2|P1\endcsname{0}
\expandafter\def\csname cvn@ext1.ext1|det_default|audioseal_streaming_a0.5|cosyvoice2|P1\endcsname{0}
\expandafter\def\csname cvd@ext1.ext1|det_default|audioseal_streaming_a0.5|cosyvoice2|P1\endcsname{300}
\expandafter\def\csname cv@ext1.ext1|det_default|audioseal_streaming_a0.5|cosyvoice2|P1+A\endcsname{0}
\expandafter\def\csname cvlo@ext1.ext1|det_default|audioseal_streaming_a0.5|cosyvoice2|P1+A\endcsname{0}
\expandafter\def\csname cvhi@ext1.ext1|det_default|audioseal_streaming_a0.5|cosyvoice2|P1+A\endcsname{0}
\expandafter\def\csname cvn@ext1.ext1|det_default|audioseal_streaming_a0.5|cosyvoice2|P1+A\endcsname{0}
\expandafter\def\csname cvd@ext1.ext1|det_default|audioseal_streaming_a0.5|cosyvoice2|P1+A\endcsname{300}
\expandafter\def\csname cv@ext1.ext1|det_default|audioseal_streaming_a0.5|cosyvoice2|P2\endcsname{0.62}
\expandafter\def\csname cvlo@ext1.ext1|det_default|audioseal_streaming_a0.5|cosyvoice2|P2\endcsname{0.561}
\expandafter\def\csname cvhi@ext1.ext1|det_default|audioseal_streaming_a0.5|cosyvoice2|P2\endcsname{0.679}
\expandafter\def\csname cvn@ext1.ext1|det_default|audioseal_streaming_a0.5|cosyvoice2|P2\endcsname{186}
\expandafter\def\csname cvd@ext1.ext1|det_default|audioseal_streaming_a0.5|cosyvoice2|P2\endcsname{300}
\expandafter\def\csname cv@ext1.ext1|det_default|audioseal_streaming_a0.5|cosyvoice2|P2+A\endcsname{0}
\expandafter\def\csname cvlo@ext1.ext1|det_default|audioseal_streaming_a0.5|cosyvoice2|P2+A\endcsname{0}
\expandafter\def\csname cvhi@ext1.ext1|det_default|audioseal_streaming_a0.5|cosyvoice2|P2+A\endcsname{0}
\expandafter\def\csname cvn@ext1.ext1|det_default|audioseal_streaming_a0.5|cosyvoice2|P2+A\endcsname{0}
\expandafter\def\csname cvd@ext1.ext1|det_default|audioseal_streaming_a0.5|cosyvoice2|P2+A\endcsname{300}
\expandafter\def\csname cv@ext1.ext1|det_default|audioseal_streaming_a0.5|cosyvoice2|P3\endcsname{0}
\expandafter\def\csname cvlo@ext1.ext1|det_default|audioseal_streaming_a0.5|cosyvoice2|P3\endcsname{0}
\expandafter\def\csname cvhi@ext1.ext1|det_default|audioseal_streaming_a0.5|cosyvoice2|P3\endcsname{0}
\expandafter\def\csname cvn@ext1.ext1|det_default|audioseal_streaming_a0.5|cosyvoice2|P3\endcsname{0}
\expandafter\def\csname cvd@ext1.ext1|det_default|audioseal_streaming_a0.5|cosyvoice2|P3\endcsname{300}
\expandafter\def\csname cv@ext1.ext1|det_default|audioseal_streaming_a0.5|cosyvoice2|P3+A\endcsname{0}
\expandafter\def\csname cvlo@ext1.ext1|det_default|audioseal_streaming_a0.5|cosyvoice2|P3+A\endcsname{0}
\expandafter\def\csname cvhi@ext1.ext1|det_default|audioseal_streaming_a0.5|cosyvoice2|P3+A\endcsname{0}
\expandafter\def\csname cvn@ext1.ext1|det_default|audioseal_streaming_a0.5|cosyvoice2|P3+A\endcsname{0}
\expandafter\def\csname cvd@ext1.ext1|det_default|audioseal_streaming_a0.5|cosyvoice2|P3+A\endcsname{300}
\expandafter\def\csname cv@ext1.ext1|det_default|audioseal_streaming_a0.5|cosyvoice2|P4a\endcsname{0}
\expandafter\def\csname cvlo@ext1.ext1|det_default|audioseal_streaming_a0.5|cosyvoice2|P4a\endcsname{0}
\expandafter\def\csname cvhi@ext1.ext1|det_default|audioseal_streaming_a0.5|cosyvoice2|P4a\endcsname{0}
\expandafter\def\csname cvn@ext1.ext1|det_default|audioseal_streaming_a0.5|cosyvoice2|P4a\endcsname{0}
\expandafter\def\csname cvd@ext1.ext1|det_default|audioseal_streaming_a0.5|cosyvoice2|P4a\endcsname{300}
\expandafter\def\csname cv@ext1.ext1|det_default|audioseal_streaming_a0.5|cosyvoice2|P4a+A\endcsname{0}
\expandafter\def\csname cvlo@ext1.ext1|det_default|audioseal_streaming_a0.5|cosyvoice2|P4a+A\endcsname{0}
\expandafter\def\csname cvhi@ext1.ext1|det_default|audioseal_streaming_a0.5|cosyvoice2|P4a+A\endcsname{0}
\expandafter\def\csname cvn@ext1.ext1|det_default|audioseal_streaming_a0.5|cosyvoice2|P4a+A\endcsname{0}
\expandafter\def\csname cvd@ext1.ext1|det_default|audioseal_streaming_a0.5|cosyvoice2|P4a+A\endcsname{300}
\expandafter\def\csname cv@ext1.ext1|det_default|audioseal_streaming_a0.5|cosyvoice2|clean\endcsname{1}
\expandafter\def\csname cvlo@ext1.ext1|det_default|audioseal_streaming_a0.5|cosyvoice2|clean\endcsname{1}
\expandafter\def\csname cvhi@ext1.ext1|det_default|audioseal_streaming_a0.5|cosyvoice2|clean\endcsname{1}
\expandafter\def\csname cvn@ext1.ext1|det_default|audioseal_streaming_a0.5|cosyvoice2|clean\endcsname{300}
\expandafter\def\csname cvd@ext1.ext1|det_default|audioseal_streaming_a0.5|cosyvoice2|clean\endcsname{300}
\expandafter\def\csname cv@ext1.ext1|det_default|audioseal_streaming_a0.5|f5tts|C0\endcsname{1}
\expandafter\def\csname cvlo@ext1.ext1|det_default|audioseal_streaming_a0.5|f5tts|C0\endcsname{1}
\expandafter\def\csname cvhi@ext1.ext1|det_default|audioseal_streaming_a0.5|f5tts|C0\endcsname{1}
\expandafter\def\csname cvn@ext1.ext1|det_default|audioseal_streaming_a0.5|f5tts|C0\endcsname{298}
\expandafter\def\csname cvd@ext1.ext1|det_default|audioseal_streaming_a0.5|f5tts|C0\endcsname{298}
\expandafter\def\csname cv@ext1.ext1|det_default|audioseal_streaming_a0.5|f5tts|C1b\endcsname{0}
\expandafter\def\csname cvlo@ext1.ext1|det_default|audioseal_streaming_a0.5|f5tts|C1b\endcsname{0}
\expandafter\def\csname cvhi@ext1.ext1|det_default|audioseal_streaming_a0.5|f5tts|C1b\endcsname{0}
\expandafter\def\csname cvn@ext1.ext1|det_default|audioseal_streaming_a0.5|f5tts|C1b\endcsname{0}
\expandafter\def\csname cvd@ext1.ext1|det_default|audioseal_streaming_a0.5|f5tts|C1b\endcsname{298}
\expandafter\def\csname cv@ext1.ext1|det_default|audioseal_streaming_a0.5|f5tts|P1\endcsname{0}
\expandafter\def\csname cvlo@ext1.ext1|det_default|audioseal_streaming_a0.5|f5tts|P1\endcsname{0}
\expandafter\def\csname cvhi@ext1.ext1|det_default|audioseal_streaming_a0.5|f5tts|P1\endcsname{0}
\expandafter\def\csname cvn@ext1.ext1|det_default|audioseal_streaming_a0.5|f5tts|P1\endcsname{0}
\expandafter\def\csname cvd@ext1.ext1|det_default|audioseal_streaming_a0.5|f5tts|P1\endcsname{298}
\expandafter\def\csname cv@ext1.ext1|det_default|audioseal_streaming_a0.5|f5tts|P1+A\endcsname{0}
\expandafter\def\csname cvlo@ext1.ext1|det_default|audioseal_streaming_a0.5|f5tts|P1+A\endcsname{0}
\expandafter\def\csname cvhi@ext1.ext1|det_default|audioseal_streaming_a0.5|f5tts|P1+A\endcsname{0}
\expandafter\def\csname cvn@ext1.ext1|det_default|audioseal_streaming_a0.5|f5tts|P1+A\endcsname{0}
\expandafter\def\csname cvd@ext1.ext1|det_default|audioseal_streaming_a0.5|f5tts|P1+A\endcsname{298}
\expandafter\def\csname cv@ext1.ext1|det_default|audioseal_streaming_a0.5|f5tts|P2\endcsname{0.302}
\expandafter\def\csname cvlo@ext1.ext1|det_default|audioseal_streaming_a0.5|f5tts|P2\endcsname{0.247}
\expandafter\def\csname cvhi@ext1.ext1|det_default|audioseal_streaming_a0.5|f5tts|P2\endcsname{0.361}
\expandafter\def\csname cvn@ext1.ext1|det_default|audioseal_streaming_a0.5|f5tts|P2\endcsname{90}
\expandafter\def\csname cvd@ext1.ext1|det_default|audioseal_streaming_a0.5|f5tts|P2\endcsname{298}
\expandafter\def\csname cv@ext1.ext1|det_default|audioseal_streaming_a0.5|f5tts|P2+A\endcsname{0}
\expandafter\def\csname cvlo@ext1.ext1|det_default|audioseal_streaming_a0.5|f5tts|P2+A\endcsname{0}
\expandafter\def\csname cvhi@ext1.ext1|det_default|audioseal_streaming_a0.5|f5tts|P2+A\endcsname{0}
\expandafter\def\csname cvn@ext1.ext1|det_default|audioseal_streaming_a0.5|f5tts|P2+A\endcsname{0}
\expandafter\def\csname cvd@ext1.ext1|det_default|audioseal_streaming_a0.5|f5tts|P2+A\endcsname{298}
\expandafter\def\csname cv@ext1.ext1|det_default|audioseal_streaming_a0.5|f5tts|P3\endcsname{0}
\expandafter\def\csname cvlo@ext1.ext1|det_default|audioseal_streaming_a0.5|f5tts|P3\endcsname{0}
\expandafter\def\csname cvhi@ext1.ext1|det_default|audioseal_streaming_a0.5|f5tts|P3\endcsname{0}
\expandafter\def\csname cvn@ext1.ext1|det_default|audioseal_streaming_a0.5|f5tts|P3\endcsname{0}
\expandafter\def\csname cvd@ext1.ext1|det_default|audioseal_streaming_a0.5|f5tts|P3\endcsname{298}
\expandafter\def\csname cv@ext1.ext1|det_default|audioseal_streaming_a0.5|f5tts|P3+A\endcsname{0}
\expandafter\def\csname cvlo@ext1.ext1|det_default|audioseal_streaming_a0.5|f5tts|P3+A\endcsname{0}
\expandafter\def\csname cvhi@ext1.ext1|det_default|audioseal_streaming_a0.5|f5tts|P3+A\endcsname{0}
\expandafter\def\csname cvn@ext1.ext1|det_default|audioseal_streaming_a0.5|f5tts|P3+A\endcsname{0}
\expandafter\def\csname cvd@ext1.ext1|det_default|audioseal_streaming_a0.5|f5tts|P3+A\endcsname{298}
\expandafter\def\csname cv@ext1.ext1|det_default|audioseal_streaming_a0.5|f5tts|P4a\endcsname{0}
\expandafter\def\csname cvlo@ext1.ext1|det_default|audioseal_streaming_a0.5|f5tts|P4a\endcsname{0}
\expandafter\def\csname cvhi@ext1.ext1|det_default|audioseal_streaming_a0.5|f5tts|P4a\endcsname{0}
\expandafter\def\csname cvn@ext1.ext1|det_default|audioseal_streaming_a0.5|f5tts|P4a\endcsname{0}
\expandafter\def\csname cvd@ext1.ext1|det_default|audioseal_streaming_a0.5|f5tts|P4a\endcsname{298}
\expandafter\def\csname cv@ext1.ext1|det_default|audioseal_streaming_a0.5|f5tts|P4a+A\endcsname{0}
\expandafter\def\csname cvlo@ext1.ext1|det_default|audioseal_streaming_a0.5|f5tts|P4a+A\endcsname{0}
\expandafter\def\csname cvhi@ext1.ext1|det_default|audioseal_streaming_a0.5|f5tts|P4a+A\endcsname{0}
\expandafter\def\csname cvn@ext1.ext1|det_default|audioseal_streaming_a0.5|f5tts|P4a+A\endcsname{0}
\expandafter\def\csname cvd@ext1.ext1|det_default|audioseal_streaming_a0.5|f5tts|P4a+A\endcsname{298}
\expandafter\def\csname cv@ext1.ext1|det_default|audioseal_streaming_a0.5|f5tts|clean\endcsname{1}
\expandafter\def\csname cvlo@ext1.ext1|det_default|audioseal_streaming_a0.5|f5tts|clean\endcsname{1}
\expandafter\def\csname cvhi@ext1.ext1|det_default|audioseal_streaming_a0.5|f5tts|clean\endcsname{1}
\expandafter\def\csname cvn@ext1.ext1|det_default|audioseal_streaming_a0.5|f5tts|clean\endcsname{298}
\expandafter\def\csname cvd@ext1.ext1|det_default|audioseal_streaming_a0.5|f5tts|clean\endcsname{298}
\expandafter\def\csname cv@ext1.ext1|det_default|aware_tol9|chatterbox|C0\endcsname{1}
\expandafter\def\csname cvlo@ext1.ext1|det_default|aware_tol9|chatterbox|C0\endcsname{1}
\expandafter\def\csname cvhi@ext1.ext1|det_default|aware_tol9|chatterbox|C0\endcsname{1}
\expandafter\def\csname cvn@ext1.ext1|det_default|aware_tol9|chatterbox|C0\endcsname{300}
\expandafter\def\csname cvd@ext1.ext1|det_default|aware_tol9|chatterbox|C0\endcsname{300}
\expandafter\def\csname cv@ext1.ext1|det_default|aware_tol9|chatterbox|C1b\endcsname{1}
\expandafter\def\csname cvlo@ext1.ext1|det_default|aware_tol9|chatterbox|C1b\endcsname{1}
\expandafter\def\csname cvhi@ext1.ext1|det_default|aware_tol9|chatterbox|C1b\endcsname{1}
\expandafter\def\csname cvn@ext1.ext1|det_default|aware_tol9|chatterbox|C1b\endcsname{300}
\expandafter\def\csname cvd@ext1.ext1|det_default|aware_tol9|chatterbox|C1b\endcsname{300}
\expandafter\def\csname cv@ext1.ext1|det_default|aware_tol9|chatterbox|P1\endcsname{0.443}
\expandafter\def\csname cvlo@ext1.ext1|det_default|aware_tol9|chatterbox|P1\endcsname{0.386}
\expandafter\def\csname cvhi@ext1.ext1|det_default|aware_tol9|chatterbox|P1\endcsname{0.5}
\expandafter\def\csname cvn@ext1.ext1|det_default|aware_tol9|chatterbox|P1\endcsname{133}
\expandafter\def\csname cvd@ext1.ext1|det_default|aware_tol9|chatterbox|P1\endcsname{300}
\expandafter\def\csname cv@ext1.ext1|det_default|aware_tol9|chatterbox|P1+A\endcsname{0.417}
\expandafter\def\csname cvlo@ext1.ext1|det_default|aware_tol9|chatterbox|P1+A\endcsname{0.354}
\expandafter\def\csname cvhi@ext1.ext1|det_default|aware_tol9|chatterbox|P1+A\endcsname{0.483}
\expandafter\def\csname cvn@ext1.ext1|det_default|aware_tol9|chatterbox|P1+A\endcsname{125}
\expandafter\def\csname cvd@ext1.ext1|det_default|aware_tol9|chatterbox|P1+A\endcsname{300}
\expandafter\def\csname cv@ext1.ext1|det_default|aware_tol9|chatterbox|P2\endcsname{0.457}
\expandafter\def\csname cvlo@ext1.ext1|det_default|aware_tol9|chatterbox|P2\endcsname{0.395}
\expandafter\def\csname cvhi@ext1.ext1|det_default|aware_tol9|chatterbox|P2\endcsname{0.522}
\expandafter\def\csname cvn@ext1.ext1|det_default|aware_tol9|chatterbox|P2\endcsname{137}
\expandafter\def\csname cvd@ext1.ext1|det_default|aware_tol9|chatterbox|P2\endcsname{300}
\expandafter\def\csname cv@ext1.ext1|det_default|aware_tol9|chatterbox|P2+A\endcsname{0.31}
\expandafter\def\csname cvlo@ext1.ext1|det_default|aware_tol9|chatterbox|P2+A\endcsname{0.257}
\expandafter\def\csname cvhi@ext1.ext1|det_default|aware_tol9|chatterbox|P2+A\endcsname{0.369}
\expandafter\def\csname cvn@ext1.ext1|det_default|aware_tol9|chatterbox|P2+A\endcsname{93}
\expandafter\def\csname cvd@ext1.ext1|det_default|aware_tol9|chatterbox|P2+A\endcsname{300}
\expandafter\def\csname cv@ext1.ext1|det_default|aware_tol9|chatterbox|P3\endcsname{0.27}
\expandafter\def\csname cvlo@ext1.ext1|det_default|aware_tol9|chatterbox|P3\endcsname{0.218}
\expandafter\def\csname cvhi@ext1.ext1|det_default|aware_tol9|chatterbox|P3\endcsname{0.327}
\expandafter\def\csname cvn@ext1.ext1|det_default|aware_tol9|chatterbox|P3\endcsname{81}
\expandafter\def\csname cvd@ext1.ext1|det_default|aware_tol9|chatterbox|P3\endcsname{300}
\expandafter\def\csname cv@ext1.ext1|det_default|aware_tol9|chatterbox|P3+A\endcsname{0.267}
\expandafter\def\csname cvlo@ext1.ext1|det_default|aware_tol9|chatterbox|P3+A\endcsname{0.206}
\expandafter\def\csname cvhi@ext1.ext1|det_default|aware_tol9|chatterbox|P3+A\endcsname{0.325}
\expandafter\def\csname cvn@ext1.ext1|det_default|aware_tol9|chatterbox|P3+A\endcsname{80}
\expandafter\def\csname cvd@ext1.ext1|det_default|aware_tol9|chatterbox|P3+A\endcsname{300}
\expandafter\def\csname cv@ext1.ext1|det_default|aware_tol9|chatterbox|P4a\endcsname{0.0233}
\expandafter\def\csname cvlo@ext1.ext1|det_default|aware_tol9|chatterbox|P4a\endcsname{0.0066}
\expandafter\def\csname cvhi@ext1.ext1|det_default|aware_tol9|chatterbox|P4a\endcsname{0.0438}
\expandafter\def\csname cvn@ext1.ext1|det_default|aware_tol9|chatterbox|P4a\endcsname{7}
\expandafter\def\csname cvd@ext1.ext1|det_default|aware_tol9|chatterbox|P4a\endcsname{300}
\expandafter\def\csname cv@ext1.ext1|det_default|aware_tol9|chatterbox|P4a+A\endcsname{0.05}
\expandafter\def\csname cvlo@ext1.ext1|det_default|aware_tol9|chatterbox|P4a+A\endcsname{0.0266}
\expandafter\def\csname cvhi@ext1.ext1|det_default|aware_tol9|chatterbox|P4a+A\endcsname{0.0792}
\expandafter\def\csname cvn@ext1.ext1|det_default|aware_tol9|chatterbox|P4a+A\endcsname{15}
\expandafter\def\csname cvd@ext1.ext1|det_default|aware_tol9|chatterbox|P4a+A\endcsname{300}
\expandafter\def\csname cv@ext1.ext1|det_default|aware_tol9|chatterbox|clean\endcsname{1}
\expandafter\def\csname cvlo@ext1.ext1|det_default|aware_tol9|chatterbox|clean\endcsname{1}
\expandafter\def\csname cvhi@ext1.ext1|det_default|aware_tol9|chatterbox|clean\endcsname{1}
\expandafter\def\csname cvn@ext1.ext1|det_default|aware_tol9|chatterbox|clean\endcsname{300}
\expandafter\def\csname cvd@ext1.ext1|det_default|aware_tol9|chatterbox|clean\endcsname{300}
\expandafter\def\csname cv@ext1.ext1|det_default|aware_tol9|cosyvoice2|C0\endcsname{1}
\expandafter\def\csname cvlo@ext1.ext1|det_default|aware_tol9|cosyvoice2|C0\endcsname{1}
\expandafter\def\csname cvhi@ext1.ext1|det_default|aware_tol9|cosyvoice2|C0\endcsname{1}
\expandafter\def\csname cvn@ext1.ext1|det_default|aware_tol9|cosyvoice2|C0\endcsname{300}
\expandafter\def\csname cvd@ext1.ext1|det_default|aware_tol9|cosyvoice2|C0\endcsname{300}
\expandafter\def\csname cv@ext1.ext1|det_default|aware_tol9|cosyvoice2|C1b\endcsname{1}
\expandafter\def\csname cvlo@ext1.ext1|det_default|aware_tol9|cosyvoice2|C1b\endcsname{1}
\expandafter\def\csname cvhi@ext1.ext1|det_default|aware_tol9|cosyvoice2|C1b\endcsname{1}
\expandafter\def\csname cvn@ext1.ext1|det_default|aware_tol9|cosyvoice2|C1b\endcsname{300}
\expandafter\def\csname cvd@ext1.ext1|det_default|aware_tol9|cosyvoice2|C1b\endcsname{300}
\expandafter\def\csname cv@ext1.ext1|det_default|aware_tol9|cosyvoice2|P1\endcsname{0.473}
\expandafter\def\csname cvlo@ext1.ext1|det_default|aware_tol9|cosyvoice2|P1\endcsname{0.407}
\expandafter\def\csname cvhi@ext1.ext1|det_default|aware_tol9|cosyvoice2|P1\endcsname{0.543}
\expandafter\def\csname cvn@ext1.ext1|det_default|aware_tol9|cosyvoice2|P1\endcsname{142}
\expandafter\def\csname cvd@ext1.ext1|det_default|aware_tol9|cosyvoice2|P1\endcsname{300}
\expandafter\def\csname cv@ext1.ext1|det_default|aware_tol9|cosyvoice2|P1+A\endcsname{0.503}
\expandafter\def\csname cvlo@ext1.ext1|det_default|aware_tol9|cosyvoice2|P1+A\endcsname{0.434}
\expandafter\def\csname cvhi@ext1.ext1|det_default|aware_tol9|cosyvoice2|P1+A\endcsname{0.574}
\expandafter\def\csname cvn@ext1.ext1|det_default|aware_tol9|cosyvoice2|P1+A\endcsname{151}
\expandafter\def\csname cvd@ext1.ext1|det_default|aware_tol9|cosyvoice2|P1+A\endcsname{300}
\expandafter\def\csname cv@ext1.ext1|det_default|aware_tol9|cosyvoice2|P2\endcsname{0.477}
\expandafter\def\csname cvlo@ext1.ext1|det_default|aware_tol9|cosyvoice2|P2\endcsname{0.41}
\expandafter\def\csname cvhi@ext1.ext1|det_default|aware_tol9|cosyvoice2|P2\endcsname{0.548}
\expandafter\def\csname cvn@ext1.ext1|det_default|aware_tol9|cosyvoice2|P2\endcsname{143}
\expandafter\def\csname cvd@ext1.ext1|det_default|aware_tol9|cosyvoice2|P2\endcsname{300}
\expandafter\def\csname cv@ext1.ext1|det_default|aware_tol9|cosyvoice2|P2+A\endcsname{0.357}
\expandafter\def\csname cvlo@ext1.ext1|det_default|aware_tol9|cosyvoice2|P2+A\endcsname{0.293}
\expandafter\def\csname cvhi@ext1.ext1|det_default|aware_tol9|cosyvoice2|P2+A\endcsname{0.421}
\expandafter\def\csname cvn@ext1.ext1|det_default|aware_tol9|cosyvoice2|P2+A\endcsname{107}
\expandafter\def\csname cvd@ext1.ext1|det_default|aware_tol9|cosyvoice2|P2+A\endcsname{300}
\expandafter\def\csname cv@ext1.ext1|det_default|aware_tol9|cosyvoice2|P3\endcsname{0.247}
\expandafter\def\csname cvlo@ext1.ext1|det_default|aware_tol9|cosyvoice2|P3\endcsname{0.191}
\expandafter\def\csname cvhi@ext1.ext1|det_default|aware_tol9|cosyvoice2|P3\endcsname{0.309}
\expandafter\def\csname cvn@ext1.ext1|det_default|aware_tol9|cosyvoice2|P3\endcsname{74}
\expandafter\def\csname cvd@ext1.ext1|det_default|aware_tol9|cosyvoice2|P3\endcsname{300}
\expandafter\def\csname cv@ext1.ext1|det_default|aware_tol9|cosyvoice2|P3+A\endcsname{0.27}
\expandafter\def\csname cvlo@ext1.ext1|det_default|aware_tol9|cosyvoice2|P3+A\endcsname{0.206}
\expandafter\def\csname cvhi@ext1.ext1|det_default|aware_tol9|cosyvoice2|P3+A\endcsname{0.338}
\expandafter\def\csname cvn@ext1.ext1|det_default|aware_tol9|cosyvoice2|P3+A\endcsname{81}
\expandafter\def\csname cvd@ext1.ext1|det_default|aware_tol9|cosyvoice2|P3+A\endcsname{300}
\expandafter\def\csname cv@ext1.ext1|det_default|aware_tol9|cosyvoice2|P4a\endcsname{0.0333}
\expandafter\def\csname cvlo@ext1.ext1|det_default|aware_tol9|cosyvoice2|P4a\endcsname{0.0133}
\expandafter\def\csname cvhi@ext1.ext1|det_default|aware_tol9|cosyvoice2|P4a\endcsname{0.0572}
\expandafter\def\csname cvn@ext1.ext1|det_default|aware_tol9|cosyvoice2|P4a\endcsname{10}
\expandafter\def\csname cvd@ext1.ext1|det_default|aware_tol9|cosyvoice2|P4a\endcsname{300}
\expandafter\def\csname cv@ext1.ext1|det_default|aware_tol9|cosyvoice2|P4a+A\endcsname{0.0233}
\expandafter\def\csname cvlo@ext1.ext1|det_default|aware_tol9|cosyvoice2|P4a+A\endcsname{0.0067}
\expandafter\def\csname cvhi@ext1.ext1|det_default|aware_tol9|cosyvoice2|P4a+A\endcsname{0.0438}
\expandafter\def\csname cvn@ext1.ext1|det_default|aware_tol9|cosyvoice2|P4a+A\endcsname{7}
\expandafter\def\csname cvd@ext1.ext1|det_default|aware_tol9|cosyvoice2|P4a+A\endcsname{300}
\expandafter\def\csname cv@ext1.ext1|det_default|aware_tol9|cosyvoice2|clean\endcsname{1}
\expandafter\def\csname cvlo@ext1.ext1|det_default|aware_tol9|cosyvoice2|clean\endcsname{1}
\expandafter\def\csname cvhi@ext1.ext1|det_default|aware_tol9|cosyvoice2|clean\endcsname{1}
\expandafter\def\csname cvn@ext1.ext1|det_default|aware_tol9|cosyvoice2|clean\endcsname{300}
\expandafter\def\csname cvd@ext1.ext1|det_default|aware_tol9|cosyvoice2|clean\endcsname{300}
\expandafter\def\csname cv@ext1.ext1|det_default|aware_tol9|f5tts|C0\endcsname{1}
\expandafter\def\csname cvlo@ext1.ext1|det_default|aware_tol9|f5tts|C0\endcsname{1}
\expandafter\def\csname cvhi@ext1.ext1|det_default|aware_tol9|f5tts|C0\endcsname{1}
\expandafter\def\csname cvn@ext1.ext1|det_default|aware_tol9|f5tts|C0\endcsname{298}
\expandafter\def\csname cvd@ext1.ext1|det_default|aware_tol9|f5tts|C0\endcsname{298}
\expandafter\def\csname cv@ext1.ext1|det_default|aware_tol9|f5tts|C1b\endcsname{0.993}
\expandafter\def\csname cvlo@ext1.ext1|det_default|aware_tol9|f5tts|C1b\endcsname{0.983}
\expandafter\def\csname cvhi@ext1.ext1|det_default|aware_tol9|f5tts|C1b\endcsname{1}
\expandafter\def\csname cvn@ext1.ext1|det_default|aware_tol9|f5tts|C1b\endcsname{296}
\expandafter\def\csname cvd@ext1.ext1|det_default|aware_tol9|f5tts|C1b\endcsname{298}
\expandafter\def\csname cv@ext1.ext1|det_default|aware_tol9|f5tts|P1\endcsname{0.332}
\expandafter\def\csname cvlo@ext1.ext1|det_default|aware_tol9|f5tts|P1\endcsname{0.273}
\expandafter\def\csname cvhi@ext1.ext1|det_default|aware_tol9|f5tts|P1\endcsname{0.391}
\expandafter\def\csname cvn@ext1.ext1|det_default|aware_tol9|f5tts|P1\endcsname{99}
\expandafter\def\csname cvd@ext1.ext1|det_default|aware_tol9|f5tts|P1\endcsname{298}
\expandafter\def\csname cv@ext1.ext1|det_default|aware_tol9|f5tts|P1+A\endcsname{0.336}
\expandafter\def\csname cvlo@ext1.ext1|det_default|aware_tol9|f5tts|P1+A\endcsname{0.274}
\expandafter\def\csname cvhi@ext1.ext1|det_default|aware_tol9|f5tts|P1+A\endcsname{0.397}
\expandafter\def\csname cvn@ext1.ext1|det_default|aware_tol9|f5tts|P1+A\endcsname{100}
\expandafter\def\csname cvd@ext1.ext1|det_default|aware_tol9|f5tts|P1+A\endcsname{298}
\expandafter\def\csname cv@ext1.ext1|det_default|aware_tol9|f5tts|P2\endcsname{0.346}
\expandafter\def\csname cvlo@ext1.ext1|det_default|aware_tol9|f5tts|P2\endcsname{0.279}
\expandafter\def\csname cvhi@ext1.ext1|det_default|aware_tol9|f5tts|P2\endcsname{0.41}
\expandafter\def\csname cvn@ext1.ext1|det_default|aware_tol9|f5tts|P2\endcsname{103}
\expandafter\def\csname cvd@ext1.ext1|det_default|aware_tol9|f5tts|P2\endcsname{298}
\expandafter\def\csname cv@ext1.ext1|det_default|aware_tol9|f5tts|P2+A\endcsname{0.235}
\expandafter\def\csname cvlo@ext1.ext1|det_default|aware_tol9|f5tts|P2+A\endcsname{0.177}
\expandafter\def\csname cvhi@ext1.ext1|det_default|aware_tol9|f5tts|P2+A\endcsname{0.297}
\expandafter\def\csname cvn@ext1.ext1|det_default|aware_tol9|f5tts|P2+A\endcsname{70}
\expandafter\def\csname cvd@ext1.ext1|det_default|aware_tol9|f5tts|P2+A\endcsname{298}
\expandafter\def\csname cv@ext1.ext1|det_default|aware_tol9|f5tts|P3\endcsname{0.228}
\expandafter\def\csname cvlo@ext1.ext1|det_default|aware_tol9|f5tts|P3\endcsname{0.175}
\expandafter\def\csname cvhi@ext1.ext1|det_default|aware_tol9|f5tts|P3\endcsname{0.281}
\expandafter\def\csname cvn@ext1.ext1|det_default|aware_tol9|f5tts|P3\endcsname{68}
\expandafter\def\csname cvd@ext1.ext1|det_default|aware_tol9|f5tts|P3\endcsname{298}
\expandafter\def\csname cv@ext1.ext1|det_default|aware_tol9|f5tts|P3+A\endcsname{0.191}
\expandafter\def\csname cvlo@ext1.ext1|det_default|aware_tol9|f5tts|P3+A\endcsname{0.139}
\expandafter\def\csname cvhi@ext1.ext1|det_default|aware_tol9|f5tts|P3+A\endcsname{0.247}
\expandafter\def\csname cvn@ext1.ext1|det_default|aware_tol9|f5tts|P3+A\endcsname{57}
\expandafter\def\csname cvd@ext1.ext1|det_default|aware_tol9|f5tts|P3+A\endcsname{298}
\expandafter\def\csname cv@ext1.ext1|det_default|aware_tol9|f5tts|P4a\endcsname{0.0201}
\expandafter\def\csname cvlo@ext1.ext1|det_default|aware_tol9|f5tts|P4a\endcsname{0.0034}
\expandafter\def\csname cvhi@ext1.ext1|det_default|aware_tol9|f5tts|P4a\endcsname{0.0403}
\expandafter\def\csname cvn@ext1.ext1|det_default|aware_tol9|f5tts|P4a\endcsname{6}
\expandafter\def\csname cvd@ext1.ext1|det_default|aware_tol9|f5tts|P4a\endcsname{298}
\expandafter\def\csname cv@ext1.ext1|det_default|aware_tol9|f5tts|P4a+A\endcsname{0.0302}
\expandafter\def\csname cvlo@ext1.ext1|det_default|aware_tol9|f5tts|P4a+A\endcsname{0.0102}
\expandafter\def\csname cvhi@ext1.ext1|det_default|aware_tol9|f5tts|P4a+A\endcsname{0.0537}
\expandafter\def\csname cvn@ext1.ext1|det_default|aware_tol9|f5tts|P4a+A\endcsname{9}
\expandafter\def\csname cvd@ext1.ext1|det_default|aware_tol9|f5tts|P4a+A\endcsname{298}
\expandafter\def\csname cv@ext1.ext1|det_default|aware_tol9|f5tts|clean\endcsname{1}
\expandafter\def\csname cvlo@ext1.ext1|det_default|aware_tol9|f5tts|clean\endcsname{1}
\expandafter\def\csname cvhi@ext1.ext1|det_default|aware_tol9|f5tts|clean\endcsname{1}
\expandafter\def\csname cvn@ext1.ext1|det_default|aware_tol9|f5tts|clean\endcsname{298}
\expandafter\def\csname cvd@ext1.ext1|det_default|aware_tol9|f5tts|clean\endcsname{298}
\expandafter\def\csname cv@ext1.ext1|det_default|aware|chatterbox|C0\endcsname{1}
\expandafter\def\csname cvlo@ext1.ext1|det_default|aware|chatterbox|C0\endcsname{1}
\expandafter\def\csname cvhi@ext1.ext1|det_default|aware|chatterbox|C0\endcsname{1}
\expandafter\def\csname cvn@ext1.ext1|det_default|aware|chatterbox|C0\endcsname{300}
\expandafter\def\csname cvd@ext1.ext1|det_default|aware|chatterbox|C0\endcsname{300}
\expandafter\def\csname cv@ext1.ext1|det_default|aware|chatterbox|C1b\endcsname{1}
\expandafter\def\csname cvlo@ext1.ext1|det_default|aware|chatterbox|C1b\endcsname{1}
\expandafter\def\csname cvhi@ext1.ext1|det_default|aware|chatterbox|C1b\endcsname{1}
\expandafter\def\csname cvn@ext1.ext1|det_default|aware|chatterbox|C1b\endcsname{300}
\expandafter\def\csname cvd@ext1.ext1|det_default|aware|chatterbox|C1b\endcsname{300}
\expandafter\def\csname cv@ext1.ext1|det_default|aware|chatterbox|P1\endcsname{0.843}
\expandafter\def\csname cvlo@ext1.ext1|det_default|aware|chatterbox|P1\endcsname{0.797}
\expandafter\def\csname cvhi@ext1.ext1|det_default|aware|chatterbox|P1\endcsname{0.886}
\expandafter\def\csname cvn@ext1.ext1|det_default|aware|chatterbox|P1\endcsname{253}
\expandafter\def\csname cvd@ext1.ext1|det_default|aware|chatterbox|P1\endcsname{300}
\expandafter\def\csname cv@ext1.ext1|det_default|aware|chatterbox|P1+A\endcsname{0.85}
\expandafter\def\csname cvlo@ext1.ext1|det_default|aware|chatterbox|P1+A\endcsname{0.801}
\expandafter\def\csname cvhi@ext1.ext1|det_default|aware|chatterbox|P1+A\endcsname{0.896}
\expandafter\def\csname cvn@ext1.ext1|det_default|aware|chatterbox|P1+A\endcsname{255}
\expandafter\def\csname cvd@ext1.ext1|det_default|aware|chatterbox|P1+A\endcsname{300}
\expandafter\def\csname cv@ext1.ext1|det_default|aware|chatterbox|P2\endcsname{0.837}
\expandafter\def\csname cvlo@ext1.ext1|det_default|aware|chatterbox|P2\endcsname{0.789}
\expandafter\def\csname cvhi@ext1.ext1|det_default|aware|chatterbox|P2\endcsname{0.879}
\expandafter\def\csname cvn@ext1.ext1|det_default|aware|chatterbox|P2\endcsname{251}
\expandafter\def\csname cvd@ext1.ext1|det_default|aware|chatterbox|P2\endcsname{300}
\expandafter\def\csname cv@ext1.ext1|det_default|aware|chatterbox|P2+A\endcsname{0.707}
\expandafter\def\csname cvlo@ext1.ext1|det_default|aware|chatterbox|P2+A\endcsname{0.647}
\expandafter\def\csname cvhi@ext1.ext1|det_default|aware|chatterbox|P2+A\endcsname{0.764}
\expandafter\def\csname cvn@ext1.ext1|det_default|aware|chatterbox|P2+A\endcsname{212}
\expandafter\def\csname cvd@ext1.ext1|det_default|aware|chatterbox|P2+A\endcsname{300}
\expandafter\def\csname cv@ext1.ext1|det_default|aware|chatterbox|P3\endcsname{0.727}
\expandafter\def\csname cvlo@ext1.ext1|det_default|aware|chatterbox|P3\endcsname{0.68}
\expandafter\def\csname cvhi@ext1.ext1|det_default|aware|chatterbox|P3\endcsname{0.777}
\expandafter\def\csname cvn@ext1.ext1|det_default|aware|chatterbox|P3\endcsname{218}
\expandafter\def\csname cvd@ext1.ext1|det_default|aware|chatterbox|P3\endcsname{300}
\expandafter\def\csname cv@ext1.ext1|det_default|aware|chatterbox|P3+A\endcsname{0.68}
\expandafter\def\csname cvlo@ext1.ext1|det_default|aware|chatterbox|P3+A\endcsname{0.621}
\expandafter\def\csname cvhi@ext1.ext1|det_default|aware|chatterbox|P3+A\endcsname{0.739}
\expandafter\def\csname cvn@ext1.ext1|det_default|aware|chatterbox|P3+A\endcsname{204}
\expandafter\def\csname cvd@ext1.ext1|det_default|aware|chatterbox|P3+A\endcsname{300}
\expandafter\def\csname cv@ext1.ext1|det_default|aware|chatterbox|P4a\endcsname{0.137}
\expandafter\def\csname cvlo@ext1.ext1|det_default|aware|chatterbox|P4a\endcsname{0.0967}
\expandafter\def\csname cvhi@ext1.ext1|det_default|aware|chatterbox|P4a\endcsname{0.178}
\expandafter\def\csname cvn@ext1.ext1|det_default|aware|chatterbox|P4a\endcsname{41}
\expandafter\def\csname cvd@ext1.ext1|det_default|aware|chatterbox|P4a\endcsname{300}
\expandafter\def\csname cv@ext1.ext1|det_default|aware|chatterbox|P4a+A\endcsname{0.15}
\expandafter\def\csname cvlo@ext1.ext1|det_default|aware|chatterbox|P4a+A\endcsname{0.11}
\expandafter\def\csname cvhi@ext1.ext1|det_default|aware|chatterbox|P4a+A\endcsname{0.193}
\expandafter\def\csname cvn@ext1.ext1|det_default|aware|chatterbox|P4a+A\endcsname{45}
\expandafter\def\csname cvd@ext1.ext1|det_default|aware|chatterbox|P4a+A\endcsname{300}
\expandafter\def\csname cv@ext1.ext1|det_default|aware|chatterbox|clean\endcsname{1}
\expandafter\def\csname cvlo@ext1.ext1|det_default|aware|chatterbox|clean\endcsname{1}
\expandafter\def\csname cvhi@ext1.ext1|det_default|aware|chatterbox|clean\endcsname{1}
\expandafter\def\csname cvn@ext1.ext1|det_default|aware|chatterbox|clean\endcsname{300}
\expandafter\def\csname cvd@ext1.ext1|det_default|aware|chatterbox|clean\endcsname{300}
\expandafter\def\csname cv@ext1.ext1|det_default|aware|cosyvoice2|C0\endcsname{1}
\expandafter\def\csname cvlo@ext1.ext1|det_default|aware|cosyvoice2|C0\endcsname{1}
\expandafter\def\csname cvhi@ext1.ext1|det_default|aware|cosyvoice2|C0\endcsname{1}
\expandafter\def\csname cvn@ext1.ext1|det_default|aware|cosyvoice2|C0\endcsname{300}
\expandafter\def\csname cvd@ext1.ext1|det_default|aware|cosyvoice2|C0\endcsname{300}
\expandafter\def\csname cv@ext1.ext1|det_default|aware|cosyvoice2|C1b\endcsname{1}
\expandafter\def\csname cvlo@ext1.ext1|det_default|aware|cosyvoice2|C1b\endcsname{1}
\expandafter\def\csname cvhi@ext1.ext1|det_default|aware|cosyvoice2|C1b\endcsname{1}
\expandafter\def\csname cvn@ext1.ext1|det_default|aware|cosyvoice2|C1b\endcsname{300}
\expandafter\def\csname cvd@ext1.ext1|det_default|aware|cosyvoice2|C1b\endcsname{300}
\expandafter\def\csname cv@ext1.ext1|det_default|aware|cosyvoice2|P1\endcsname{0.883}
\expandafter\def\csname cvlo@ext1.ext1|det_default|aware|cosyvoice2|P1\endcsname{0.842}
\expandafter\def\csname cvhi@ext1.ext1|det_default|aware|cosyvoice2|P1\endcsname{0.92}
\expandafter\def\csname cvn@ext1.ext1|det_default|aware|cosyvoice2|P1\endcsname{265}
\expandafter\def\csname cvd@ext1.ext1|det_default|aware|cosyvoice2|P1\endcsname{300}
\expandafter\def\csname cv@ext1.ext1|det_default|aware|cosyvoice2|P1+A\endcsname{0.887}
\expandafter\def\csname cvlo@ext1.ext1|det_default|aware|cosyvoice2|P1+A\endcsname{0.845}
\expandafter\def\csname cvhi@ext1.ext1|det_default|aware|cosyvoice2|P1+A\endcsname{0.924}
\expandafter\def\csname cvn@ext1.ext1|det_default|aware|cosyvoice2|P1+A\endcsname{266}
\expandafter\def\csname cvd@ext1.ext1|det_default|aware|cosyvoice2|P1+A\endcsname{300}
\expandafter\def\csname cv@ext1.ext1|det_default|aware|cosyvoice2|P2\endcsname{0.843}
\expandafter\def\csname cvlo@ext1.ext1|det_default|aware|cosyvoice2|P2\endcsname{0.791}
\expandafter\def\csname cvhi@ext1.ext1|det_default|aware|cosyvoice2|P2\endcsname{0.892}
\expandafter\def\csname cvn@ext1.ext1|det_default|aware|cosyvoice2|P2\endcsname{253}
\expandafter\def\csname cvd@ext1.ext1|det_default|aware|cosyvoice2|P2\endcsname{300}
\expandafter\def\csname cv@ext1.ext1|det_default|aware|cosyvoice2|P2+A\endcsname{0.773}
\expandafter\def\csname cvlo@ext1.ext1|det_default|aware|cosyvoice2|P2+A\endcsname{0.718}
\expandafter\def\csname cvhi@ext1.ext1|det_default|aware|cosyvoice2|P2+A\endcsname{0.826}
\expandafter\def\csname cvn@ext1.ext1|det_default|aware|cosyvoice2|P2+A\endcsname{232}
\expandafter\def\csname cvd@ext1.ext1|det_default|aware|cosyvoice2|P2+A\endcsname{300}
\expandafter\def\csname cv@ext1.ext1|det_default|aware|cosyvoice2|P3\endcsname{0.697}
\expandafter\def\csname cvlo@ext1.ext1|det_default|aware|cosyvoice2|P3\endcsname{0.632}
\expandafter\def\csname cvhi@ext1.ext1|det_default|aware|cosyvoice2|P3\endcsname{0.761}
\expandafter\def\csname cvn@ext1.ext1|det_default|aware|cosyvoice2|P3\endcsname{209}
\expandafter\def\csname cvd@ext1.ext1|det_default|aware|cosyvoice2|P3\endcsname{300}
\expandafter\def\csname cv@ext1.ext1|det_default|aware|cosyvoice2|P3+A\endcsname{0.73}
\expandafter\def\csname cvlo@ext1.ext1|det_default|aware|cosyvoice2|P3+A\endcsname{0.669}
\expandafter\def\csname cvhi@ext1.ext1|det_default|aware|cosyvoice2|P3+A\endcsname{0.788}
\expandafter\def\csname cvn@ext1.ext1|det_default|aware|cosyvoice2|P3+A\endcsname{219}
\expandafter\def\csname cvd@ext1.ext1|det_default|aware|cosyvoice2|P3+A\endcsname{300}
\expandafter\def\csname cv@ext1.ext1|det_default|aware|cosyvoice2|P4a\endcsname{0.133}
\expandafter\def\csname cvlo@ext1.ext1|det_default|aware|cosyvoice2|P4a\endcsname{0.0954}
\expandafter\def\csname cvhi@ext1.ext1|det_default|aware|cosyvoice2|P4a\endcsname{0.175}
\expandafter\def\csname cvn@ext1.ext1|det_default|aware|cosyvoice2|P4a\endcsname{40}
\expandafter\def\csname cvd@ext1.ext1|det_default|aware|cosyvoice2|P4a\endcsname{300}
\expandafter\def\csname cv@ext1.ext1|det_default|aware|cosyvoice2|P4a+A\endcsname{0.163}
\expandafter\def\csname cvlo@ext1.ext1|det_default|aware|cosyvoice2|P4a+A\endcsname{0.122}
\expandafter\def\csname cvhi@ext1.ext1|det_default|aware|cosyvoice2|P4a+A\endcsname{0.209}
\expandafter\def\csname cvn@ext1.ext1|det_default|aware|cosyvoice2|P4a+A\endcsname{49}
\expandafter\def\csname cvd@ext1.ext1|det_default|aware|cosyvoice2|P4a+A\endcsname{300}
\expandafter\def\csname cv@ext1.ext1|det_default|aware|cosyvoice2|clean\endcsname{1}
\expandafter\def\csname cvlo@ext1.ext1|det_default|aware|cosyvoice2|clean\endcsname{1}
\expandafter\def\csname cvhi@ext1.ext1|det_default|aware|cosyvoice2|clean\endcsname{1}
\expandafter\def\csname cvn@ext1.ext1|det_default|aware|cosyvoice2|clean\endcsname{300}
\expandafter\def\csname cvd@ext1.ext1|det_default|aware|cosyvoice2|clean\endcsname{300}
\expandafter\def\csname cv@ext1.ext1|det_default|aware|f5tts|C0\endcsname{1}
\expandafter\def\csname cvlo@ext1.ext1|det_default|aware|f5tts|C0\endcsname{1}
\expandafter\def\csname cvhi@ext1.ext1|det_default|aware|f5tts|C0\endcsname{1}
\expandafter\def\csname cvn@ext1.ext1|det_default|aware|f5tts|C0\endcsname{298}
\expandafter\def\csname cvd@ext1.ext1|det_default|aware|f5tts|C0\endcsname{298}
\expandafter\def\csname cv@ext1.ext1|det_default|aware|f5tts|C1b\endcsname{1}
\expandafter\def\csname cvlo@ext1.ext1|det_default|aware|f5tts|C1b\endcsname{1}
\expandafter\def\csname cvhi@ext1.ext1|det_default|aware|f5tts|C1b\endcsname{1}
\expandafter\def\csname cvn@ext1.ext1|det_default|aware|f5tts|C1b\endcsname{298}
\expandafter\def\csname cvd@ext1.ext1|det_default|aware|f5tts|C1b\endcsname{298}
\expandafter\def\csname cv@ext1.ext1|det_default|aware|f5tts|P1\endcsname{0.842}
\expandafter\def\csname cvlo@ext1.ext1|det_default|aware|f5tts|P1\endcsname{0.798}
\expandafter\def\csname cvhi@ext1.ext1|det_default|aware|f5tts|P1\endcsname{0.883}
\expandafter\def\csname cvn@ext1.ext1|det_default|aware|f5tts|P1\endcsname{251}
\expandafter\def\csname cvd@ext1.ext1|det_default|aware|f5tts|P1\endcsname{298}
\expandafter\def\csname cv@ext1.ext1|det_default|aware|f5tts|P1+A\endcsname{0.772}
\expandafter\def\csname cvlo@ext1.ext1|det_default|aware|f5tts|P1+A\endcsname{0.725}
\expandafter\def\csname cvhi@ext1.ext1|det_default|aware|f5tts|P1+A\endcsname{0.819}
\expandafter\def\csname cvn@ext1.ext1|det_default|aware|f5tts|P1+A\endcsname{230}
\expandafter\def\csname cvd@ext1.ext1|det_default|aware|f5tts|P1+A\endcsname{298}
\expandafter\def\csname cv@ext1.ext1|det_default|aware|f5tts|P2\endcsname{0.799}
\expandafter\def\csname cvlo@ext1.ext1|det_default|aware|f5tts|P2\endcsname{0.74}
\expandafter\def\csname cvhi@ext1.ext1|det_default|aware|f5tts|P2\endcsname{0.852}
\expandafter\def\csname cvn@ext1.ext1|det_default|aware|f5tts|P2\endcsname{238}
\expandafter\def\csname cvd@ext1.ext1|det_default|aware|f5tts|P2\endcsname{298}
\expandafter\def\csname cv@ext1.ext1|det_default|aware|f5tts|P2+A\endcsname{0.627}
\expandafter\def\csname cvlo@ext1.ext1|det_default|aware|f5tts|P2+A\endcsname{0.566}
\expandafter\def\csname cvhi@ext1.ext1|det_default|aware|f5tts|P2+A\endcsname{0.69}
\expandafter\def\csname cvn@ext1.ext1|det_default|aware|f5tts|P2+A\endcsname{187}
\expandafter\def\csname cvd@ext1.ext1|det_default|aware|f5tts|P2+A\endcsname{298}
\expandafter\def\csname cv@ext1.ext1|det_default|aware|f5tts|P3\endcsname{0.641}
\expandafter\def\csname cvlo@ext1.ext1|det_default|aware|f5tts|P3\endcsname{0.581}
\expandafter\def\csname cvhi@ext1.ext1|det_default|aware|f5tts|P3\endcsname{0.699}
\expandafter\def\csname cvn@ext1.ext1|det_default|aware|f5tts|P3\endcsname{191}
\expandafter\def\csname cvd@ext1.ext1|det_default|aware|f5tts|P3\endcsname{298}
\expandafter\def\csname cv@ext1.ext1|det_default|aware|f5tts|P3+A\endcsname{0.601}
\expandafter\def\csname cvlo@ext1.ext1|det_default|aware|f5tts|P3+A\endcsname{0.538}
\expandafter\def\csname cvhi@ext1.ext1|det_default|aware|f5tts|P3+A\endcsname{0.663}
\expandafter\def\csname cvn@ext1.ext1|det_default|aware|f5tts|P3+A\endcsname{179}
\expandafter\def\csname cvd@ext1.ext1|det_default|aware|f5tts|P3+A\endcsname{298}
\expandafter\def\csname cv@ext1.ext1|det_default|aware|f5tts|P4a\endcsname{0.104}
\expandafter\def\csname cvlo@ext1.ext1|det_default|aware|f5tts|P4a\endcsname{0.068}
\expandafter\def\csname cvhi@ext1.ext1|det_default|aware|f5tts|P4a\endcsname{0.143}
\expandafter\def\csname cvn@ext1.ext1|det_default|aware|f5tts|P4a\endcsname{31}
\expandafter\def\csname cvd@ext1.ext1|det_default|aware|f5tts|P4a\endcsname{298}
\expandafter\def\csname cv@ext1.ext1|det_default|aware|f5tts|P4a+A\endcsname{0.117}
\expandafter\def\csname cvlo@ext1.ext1|det_default|aware|f5tts|P4a+A\endcsname{0.0795}
\expandafter\def\csname cvhi@ext1.ext1|det_default|aware|f5tts|P4a+A\endcsname{0.16}
\expandafter\def\csname cvn@ext1.ext1|det_default|aware|f5tts|P4a+A\endcsname{35}
\expandafter\def\csname cvd@ext1.ext1|det_default|aware|f5tts|P4a+A\endcsname{298}
\expandafter\def\csname cv@ext1.ext1|det_default|aware|f5tts|clean\endcsname{1}
\expandafter\def\csname cvlo@ext1.ext1|det_default|aware|f5tts|clean\endcsname{1}
\expandafter\def\csname cvhi@ext1.ext1|det_default|aware|f5tts|clean\endcsname{1}
\expandafter\def\csname cvn@ext1.ext1|det_default|aware|f5tts|clean\endcsname{298}
\expandafter\def\csname cvd@ext1.ext1|det_default|aware|f5tts|clean\endcsname{298}
\expandafter\def\csname cv@ext1.ext1|det_default|craw|chatterbox|C0\endcsname{1}
\expandafter\def\csname cvlo@ext1.ext1|det_default|craw|chatterbox|C0\endcsname{1}
\expandafter\def\csname cvhi@ext1.ext1|det_default|craw|chatterbox|C0\endcsname{1}
\expandafter\def\csname cvn@ext1.ext1|det_default|craw|chatterbox|C0\endcsname{300}
\expandafter\def\csname cvd@ext1.ext1|det_default|craw|chatterbox|C0\endcsname{300}
\expandafter\def\csname cv@ext1.ext1|det_default|craw|chatterbox|C1b\endcsname{1}
\expandafter\def\csname cvlo@ext1.ext1|det_default|craw|chatterbox|C1b\endcsname{1}
\expandafter\def\csname cvhi@ext1.ext1|det_default|craw|chatterbox|C1b\endcsname{1}
\expandafter\def\csname cvn@ext1.ext1|det_default|craw|chatterbox|C1b\endcsname{300}
\expandafter\def\csname cvd@ext1.ext1|det_default|craw|chatterbox|C1b\endcsname{300}
\expandafter\def\csname cv@ext1.ext1|det_default|craw|chatterbox|P1\endcsname{1}
\expandafter\def\csname cvlo@ext1.ext1|det_default|craw|chatterbox|P1\endcsname{1}
\expandafter\def\csname cvhi@ext1.ext1|det_default|craw|chatterbox|P1\endcsname{1}
\expandafter\def\csname cvn@ext1.ext1|det_default|craw|chatterbox|P1\endcsname{300}
\expandafter\def\csname cvd@ext1.ext1|det_default|craw|chatterbox|P1\endcsname{300}
\expandafter\def\csname cv@ext1.ext1|det_default|craw|chatterbox|P1+A\endcsname{1}
\expandafter\def\csname cvlo@ext1.ext1|det_default|craw|chatterbox|P1+A\endcsname{1}
\expandafter\def\csname cvhi@ext1.ext1|det_default|craw|chatterbox|P1+A\endcsname{1}
\expandafter\def\csname cvn@ext1.ext1|det_default|craw|chatterbox|P1+A\endcsname{300}
\expandafter\def\csname cvd@ext1.ext1|det_default|craw|chatterbox|P1+A\endcsname{300}
\expandafter\def\csname cv@ext1.ext1|det_default|craw|chatterbox|P2\endcsname{1}
\expandafter\def\csname cvlo@ext1.ext1|det_default|craw|chatterbox|P2\endcsname{1}
\expandafter\def\csname cvhi@ext1.ext1|det_default|craw|chatterbox|P2\endcsname{1}
\expandafter\def\csname cvn@ext1.ext1|det_default|craw|chatterbox|P2\endcsname{300}
\expandafter\def\csname cvd@ext1.ext1|det_default|craw|chatterbox|P2\endcsname{300}
\expandafter\def\csname cv@ext1.ext1|det_default|craw|chatterbox|P2+A\endcsname{1}
\expandafter\def\csname cvlo@ext1.ext1|det_default|craw|chatterbox|P2+A\endcsname{1}
\expandafter\def\csname cvhi@ext1.ext1|det_default|craw|chatterbox|P2+A\endcsname{1}
\expandafter\def\csname cvn@ext1.ext1|det_default|craw|chatterbox|P2+A\endcsname{300}
\expandafter\def\csname cvd@ext1.ext1|det_default|craw|chatterbox|P2+A\endcsname{300}
\expandafter\def\csname cv@ext1.ext1|det_default|craw|chatterbox|P3\endcsname{1}
\expandafter\def\csname cvlo@ext1.ext1|det_default|craw|chatterbox|P3\endcsname{1}
\expandafter\def\csname cvhi@ext1.ext1|det_default|craw|chatterbox|P3\endcsname{1}
\expandafter\def\csname cvn@ext1.ext1|det_default|craw|chatterbox|P3\endcsname{300}
\expandafter\def\csname cvd@ext1.ext1|det_default|craw|chatterbox|P3\endcsname{300}
\expandafter\def\csname cv@ext1.ext1|det_default|craw|chatterbox|P3+A\endcsname{0.997}
\expandafter\def\csname cvlo@ext1.ext1|det_default|craw|chatterbox|P3+A\endcsname{0.99}
\expandafter\def\csname cvhi@ext1.ext1|det_default|craw|chatterbox|P3+A\endcsname{1}
\expandafter\def\csname cvn@ext1.ext1|det_default|craw|chatterbox|P3+A\endcsname{299}
\expandafter\def\csname cvd@ext1.ext1|det_default|craw|chatterbox|P3+A\endcsname{300}
\expandafter\def\csname cv@ext1.ext1|det_default|craw|chatterbox|P4a\endcsname{0.997}
\expandafter\def\csname cvlo@ext1.ext1|det_default|craw|chatterbox|P4a\endcsname{0.99}
\expandafter\def\csname cvhi@ext1.ext1|det_default|craw|chatterbox|P4a\endcsname{1}
\expandafter\def\csname cvn@ext1.ext1|det_default|craw|chatterbox|P4a\endcsname{299}
\expandafter\def\csname cvd@ext1.ext1|det_default|craw|chatterbox|P4a\endcsname{300}
\expandafter\def\csname cv@ext1.ext1|det_default|craw|chatterbox|P4a+A\endcsname{0.983}
\expandafter\def\csname cvlo@ext1.ext1|det_default|craw|chatterbox|P4a+A\endcsname{0.964}
\expandafter\def\csname cvhi@ext1.ext1|det_default|craw|chatterbox|P4a+A\endcsname{0.997}
\expandafter\def\csname cvn@ext1.ext1|det_default|craw|chatterbox|P4a+A\endcsname{295}
\expandafter\def\csname cvd@ext1.ext1|det_default|craw|chatterbox|P4a+A\endcsname{300}
\expandafter\def\csname cv@ext1.ext1|det_default|craw|chatterbox|clean\endcsname{1}
\expandafter\def\csname cvlo@ext1.ext1|det_default|craw|chatterbox|clean\endcsname{1}
\expandafter\def\csname cvhi@ext1.ext1|det_default|craw|chatterbox|clean\endcsname{1}
\expandafter\def\csname cvn@ext1.ext1|det_default|craw|chatterbox|clean\endcsname{300}
\expandafter\def\csname cvd@ext1.ext1|det_default|craw|chatterbox|clean\endcsname{300}
\expandafter\def\csname cv@ext1.ext1|det_default|craw|cosyvoice2|C0\endcsname{1}
\expandafter\def\csname cvlo@ext1.ext1|det_default|craw|cosyvoice2|C0\endcsname{1}
\expandafter\def\csname cvhi@ext1.ext1|det_default|craw|cosyvoice2|C0\endcsname{1}
\expandafter\def\csname cvn@ext1.ext1|det_default|craw|cosyvoice2|C0\endcsname{300}
\expandafter\def\csname cvd@ext1.ext1|det_default|craw|cosyvoice2|C0\endcsname{300}
\expandafter\def\csname cv@ext1.ext1|det_default|craw|cosyvoice2|C1b\endcsname{1}
\expandafter\def\csname cvlo@ext1.ext1|det_default|craw|cosyvoice2|C1b\endcsname{1}
\expandafter\def\csname cvhi@ext1.ext1|det_default|craw|cosyvoice2|C1b\endcsname{1}
\expandafter\def\csname cvn@ext1.ext1|det_default|craw|cosyvoice2|C1b\endcsname{300}
\expandafter\def\csname cvd@ext1.ext1|det_default|craw|cosyvoice2|C1b\endcsname{300}
\expandafter\def\csname cv@ext1.ext1|det_default|craw|cosyvoice2|P1\endcsname{1}
\expandafter\def\csname cvlo@ext1.ext1|det_default|craw|cosyvoice2|P1\endcsname{1}
\expandafter\def\csname cvhi@ext1.ext1|det_default|craw|cosyvoice2|P1\endcsname{1}
\expandafter\def\csname cvn@ext1.ext1|det_default|craw|cosyvoice2|P1\endcsname{300}
\expandafter\def\csname cvd@ext1.ext1|det_default|craw|cosyvoice2|P1\endcsname{300}
\expandafter\def\csname cv@ext1.ext1|det_default|craw|cosyvoice2|P1+A\endcsname{1}
\expandafter\def\csname cvlo@ext1.ext1|det_default|craw|cosyvoice2|P1+A\endcsname{1}
\expandafter\def\csname cvhi@ext1.ext1|det_default|craw|cosyvoice2|P1+A\endcsname{1}
\expandafter\def\csname cvn@ext1.ext1|det_default|craw|cosyvoice2|P1+A\endcsname{300}
\expandafter\def\csname cvd@ext1.ext1|det_default|craw|cosyvoice2|P1+A\endcsname{300}
\expandafter\def\csname cv@ext1.ext1|det_default|craw|cosyvoice2|P2\endcsname{1}
\expandafter\def\csname cvlo@ext1.ext1|det_default|craw|cosyvoice2|P2\endcsname{1}
\expandafter\def\csname cvhi@ext1.ext1|det_default|craw|cosyvoice2|P2\endcsname{1}
\expandafter\def\csname cvn@ext1.ext1|det_default|craw|cosyvoice2|P2\endcsname{300}
\expandafter\def\csname cvd@ext1.ext1|det_default|craw|cosyvoice2|P2\endcsname{300}
\expandafter\def\csname cv@ext1.ext1|det_default|craw|cosyvoice2|P2+A\endcsname{1}
\expandafter\def\csname cvlo@ext1.ext1|det_default|craw|cosyvoice2|P2+A\endcsname{1}
\expandafter\def\csname cvhi@ext1.ext1|det_default|craw|cosyvoice2|P2+A\endcsname{1}
\expandafter\def\csname cvn@ext1.ext1|det_default|craw|cosyvoice2|P2+A\endcsname{300}
\expandafter\def\csname cvd@ext1.ext1|det_default|craw|cosyvoice2|P2+A\endcsname{300}
\expandafter\def\csname cv@ext1.ext1|det_default|craw|cosyvoice2|P3\endcsname{1}
\expandafter\def\csname cvlo@ext1.ext1|det_default|craw|cosyvoice2|P3\endcsname{1}
\expandafter\def\csname cvhi@ext1.ext1|det_default|craw|cosyvoice2|P3\endcsname{1}
\expandafter\def\csname cvn@ext1.ext1|det_default|craw|cosyvoice2|P3\endcsname{300}
\expandafter\def\csname cvd@ext1.ext1|det_default|craw|cosyvoice2|P3\endcsname{300}
\expandafter\def\csname cv@ext1.ext1|det_default|craw|cosyvoice2|P3+A\endcsname{1}
\expandafter\def\csname cvlo@ext1.ext1|det_default|craw|cosyvoice2|P3+A\endcsname{1}
\expandafter\def\csname cvhi@ext1.ext1|det_default|craw|cosyvoice2|P3+A\endcsname{1}
\expandafter\def\csname cvn@ext1.ext1|det_default|craw|cosyvoice2|P3+A\endcsname{300}
\expandafter\def\csname cvd@ext1.ext1|det_default|craw|cosyvoice2|P3+A\endcsname{300}
\expandafter\def\csname cv@ext1.ext1|det_default|craw|cosyvoice2|P4a\endcsname{0.99}
\expandafter\def\csname cvlo@ext1.ext1|det_default|craw|cosyvoice2|P4a\endcsname{0.977}
\expandafter\def\csname cvhi@ext1.ext1|det_default|craw|cosyvoice2|P4a\endcsname{1}
\expandafter\def\csname cvn@ext1.ext1|det_default|craw|cosyvoice2|P4a\endcsname{297}
\expandafter\def\csname cvd@ext1.ext1|det_default|craw|cosyvoice2|P4a\endcsname{300}
\expandafter\def\csname cv@ext1.ext1|det_default|craw|cosyvoice2|P4a+A\endcsname{0.99}
\expandafter\def\csname cvlo@ext1.ext1|det_default|craw|cosyvoice2|P4a+A\endcsname{0.977}
\expandafter\def\csname cvhi@ext1.ext1|det_default|craw|cosyvoice2|P4a+A\endcsname{1}
\expandafter\def\csname cvn@ext1.ext1|det_default|craw|cosyvoice2|P4a+A\endcsname{297}
\expandafter\def\csname cvd@ext1.ext1|det_default|craw|cosyvoice2|P4a+A\endcsname{300}
\expandafter\def\csname cv@ext1.ext1|det_default|craw|cosyvoice2|clean\endcsname{1}
\expandafter\def\csname cvlo@ext1.ext1|det_default|craw|cosyvoice2|clean\endcsname{1}
\expandafter\def\csname cvhi@ext1.ext1|det_default|craw|cosyvoice2|clean\endcsname{1}
\expandafter\def\csname cvn@ext1.ext1|det_default|craw|cosyvoice2|clean\endcsname{300}
\expandafter\def\csname cvd@ext1.ext1|det_default|craw|cosyvoice2|clean\endcsname{300}
\expandafter\def\csname cv@ext1.ext1|det_default|craw|f5tts|C0\endcsname{1}
\expandafter\def\csname cvlo@ext1.ext1|det_default|craw|f5tts|C0\endcsname{1}
\expandafter\def\csname cvhi@ext1.ext1|det_default|craw|f5tts|C0\endcsname{1}
\expandafter\def\csname cvn@ext1.ext1|det_default|craw|f5tts|C0\endcsname{298}
\expandafter\def\csname cvd@ext1.ext1|det_default|craw|f5tts|C0\endcsname{298}
\expandafter\def\csname cv@ext1.ext1|det_default|craw|f5tts|C1b\endcsname{0.997}
\expandafter\def\csname cvlo@ext1.ext1|det_default|craw|f5tts|C1b\endcsname{0.99}
\expandafter\def\csname cvhi@ext1.ext1|det_default|craw|f5tts|C1b\endcsname{1}
\expandafter\def\csname cvn@ext1.ext1|det_default|craw|f5tts|C1b\endcsname{297}
\expandafter\def\csname cvd@ext1.ext1|det_default|craw|f5tts|C1b\endcsname{298}
\expandafter\def\csname cv@ext1.ext1|det_default|craw|f5tts|P1\endcsname{0.997}
\expandafter\def\csname cvlo@ext1.ext1|det_default|craw|f5tts|P1\endcsname{0.99}
\expandafter\def\csname cvhi@ext1.ext1|det_default|craw|f5tts|P1\endcsname{1}
\expandafter\def\csname cvn@ext1.ext1|det_default|craw|f5tts|P1\endcsname{297}
\expandafter\def\csname cvd@ext1.ext1|det_default|craw|f5tts|P1\endcsname{298}
\expandafter\def\csname cv@ext1.ext1|det_default|craw|f5tts|P1+A\endcsname{1}
\expandafter\def\csname cvlo@ext1.ext1|det_default|craw|f5tts|P1+A\endcsname{1}
\expandafter\def\csname cvhi@ext1.ext1|det_default|craw|f5tts|P1+A\endcsname{1}
\expandafter\def\csname cvn@ext1.ext1|det_default|craw|f5tts|P1+A\endcsname{298}
\expandafter\def\csname cvd@ext1.ext1|det_default|craw|f5tts|P1+A\endcsname{298}
\expandafter\def\csname cv@ext1.ext1|det_default|craw|f5tts|P2\endcsname{1}
\expandafter\def\csname cvlo@ext1.ext1|det_default|craw|f5tts|P2\endcsname{1}
\expandafter\def\csname cvhi@ext1.ext1|det_default|craw|f5tts|P2\endcsname{1}
\expandafter\def\csname cvn@ext1.ext1|det_default|craw|f5tts|P2\endcsname{298}
\expandafter\def\csname cvd@ext1.ext1|det_default|craw|f5tts|P2\endcsname{298}
\expandafter\def\csname cv@ext1.ext1|det_default|craw|f5tts|P2+A\endcsname{0.997}
\expandafter\def\csname cvlo@ext1.ext1|det_default|craw|f5tts|P2+A\endcsname{0.99}
\expandafter\def\csname cvhi@ext1.ext1|det_default|craw|f5tts|P2+A\endcsname{1}
\expandafter\def\csname cvn@ext1.ext1|det_default|craw|f5tts|P2+A\endcsname{297}
\expandafter\def\csname cvd@ext1.ext1|det_default|craw|f5tts|P2+A\endcsname{298}
\expandafter\def\csname cv@ext1.ext1|det_default|craw|f5tts|P3\endcsname{0.997}
\expandafter\def\csname cvlo@ext1.ext1|det_default|craw|f5tts|P3\endcsname{0.99}
\expandafter\def\csname cvhi@ext1.ext1|det_default|craw|f5tts|P3\endcsname{1}
\expandafter\def\csname cvn@ext1.ext1|det_default|craw|f5tts|P3\endcsname{297}
\expandafter\def\csname cvd@ext1.ext1|det_default|craw|f5tts|P3\endcsname{298}
\expandafter\def\csname cv@ext1.ext1|det_default|craw|f5tts|P3+A\endcsname{0.983}
\expandafter\def\csname cvlo@ext1.ext1|det_default|craw|f5tts|P3+A\endcsname{0.963}
\expandafter\def\csname cvhi@ext1.ext1|det_default|craw|f5tts|P3+A\endcsname{0.997}
\expandafter\def\csname cvn@ext1.ext1|det_default|craw|f5tts|P3+A\endcsname{293}
\expandafter\def\csname cvd@ext1.ext1|det_default|craw|f5tts|P3+A\endcsname{298}
\expandafter\def\csname cv@ext1.ext1|det_default|craw|f5tts|P4a\endcsname{0.97}
\expandafter\def\csname cvlo@ext1.ext1|det_default|craw|f5tts|P4a\endcsname{0.947}
\expandafter\def\csname cvhi@ext1.ext1|det_default|craw|f5tts|P4a\endcsname{0.987}
\expandafter\def\csname cvn@ext1.ext1|det_default|craw|f5tts|P4a\endcsname{289}
\expandafter\def\csname cvd@ext1.ext1|det_default|craw|f5tts|P4a\endcsname{298}
\expandafter\def\csname cv@ext1.ext1|det_default|craw|f5tts|P4a+A\endcsname{0.96}
\expandafter\def\csname cvlo@ext1.ext1|det_default|craw|f5tts|P4a+A\endcsname{0.933}
\expandafter\def\csname cvhi@ext1.ext1|det_default|craw|f5tts|P4a+A\endcsname{0.983}
\expandafter\def\csname cvn@ext1.ext1|det_default|craw|f5tts|P4a+A\endcsname{286}
\expandafter\def\csname cvd@ext1.ext1|det_default|craw|f5tts|P4a+A\endcsname{298}
\expandafter\def\csname cv@ext1.ext1|det_default|craw|f5tts|clean\endcsname{1}
\expandafter\def\csname cvlo@ext1.ext1|det_default|craw|f5tts|clean\endcsname{1}
\expandafter\def\csname cvhi@ext1.ext1|det_default|craw|f5tts|clean\endcsname{1}
\expandafter\def\csname cvn@ext1.ext1|det_default|craw|f5tts|clean\endcsname{298}
\expandafter\def\csname cvd@ext1.ext1|det_default|craw|f5tts|clean\endcsname{298}
\expandafter\def\csname cv@ext1.ext1|det_default|perth|chatterbox|C0\endcsname{1}
\expandafter\def\csname cvlo@ext1.ext1|det_default|perth|chatterbox|C0\endcsname{1}
\expandafter\def\csname cvhi@ext1.ext1|det_default|perth|chatterbox|C0\endcsname{1}
\expandafter\def\csname cvn@ext1.ext1|det_default|perth|chatterbox|C0\endcsname{300}
\expandafter\def\csname cvd@ext1.ext1|det_default|perth|chatterbox|C0\endcsname{300}
\expandafter\def\csname cv@ext1.ext1|det_default|perth|chatterbox|C1b\endcsname{1}
\expandafter\def\csname cvlo@ext1.ext1|det_default|perth|chatterbox|C1b\endcsname{1}
\expandafter\def\csname cvhi@ext1.ext1|det_default|perth|chatterbox|C1b\endcsname{1}
\expandafter\def\csname cvn@ext1.ext1|det_default|perth|chatterbox|C1b\endcsname{300}
\expandafter\def\csname cvd@ext1.ext1|det_default|perth|chatterbox|C1b\endcsname{300}
\expandafter\def\csname cv@ext1.ext1|det_default|perth|chatterbox|P1\endcsname{1}
\expandafter\def\csname cvlo@ext1.ext1|det_default|perth|chatterbox|P1\endcsname{1}
\expandafter\def\csname cvhi@ext1.ext1|det_default|perth|chatterbox|P1\endcsname{1}
\expandafter\def\csname cvn@ext1.ext1|det_default|perth|chatterbox|P1\endcsname{300}
\expandafter\def\csname cvd@ext1.ext1|det_default|perth|chatterbox|P1\endcsname{300}
\expandafter\def\csname cv@ext1.ext1|det_default|perth|chatterbox|P1+A\endcsname{0.973}
\expandafter\def\csname cvlo@ext1.ext1|det_default|perth|chatterbox|P1+A\endcsname{0.95}
\expandafter\def\csname cvhi@ext1.ext1|det_default|perth|chatterbox|P1+A\endcsname{0.993}
\expandafter\def\csname cvn@ext1.ext1|det_default|perth|chatterbox|P1+A\endcsname{292}
\expandafter\def\csname cvd@ext1.ext1|det_default|perth|chatterbox|P1+A\endcsname{300}
\expandafter\def\csname cv@ext1.ext1|det_default|perth|chatterbox|P2\endcsname{0.94}
\expandafter\def\csname cvlo@ext1.ext1|det_default|perth|chatterbox|P2\endcsname{0.914}
\expandafter\def\csname cvhi@ext1.ext1|det_default|perth|chatterbox|P2\endcsname{0.964}
\expandafter\def\csname cvn@ext1.ext1|det_default|perth|chatterbox|P2\endcsname{282}
\expandafter\def\csname cvd@ext1.ext1|det_default|perth|chatterbox|P2\endcsname{300}
\expandafter\def\csname cv@ext1.ext1|det_default|perth|chatterbox|P2+A\endcsname{0.743}
\expandafter\def\csname cvlo@ext1.ext1|det_default|perth|chatterbox|P2+A\endcsname{0.679}
\expandafter\def\csname cvhi@ext1.ext1|det_default|perth|chatterbox|P2+A\endcsname{0.798}
\expandafter\def\csname cvn@ext1.ext1|det_default|perth|chatterbox|P2+A\endcsname{223}
\expandafter\def\csname cvd@ext1.ext1|det_default|perth|chatterbox|P2+A\endcsname{300}
\expandafter\def\csname cv@ext1.ext1|det_default|perth|chatterbox|P3\endcsname{0.917}
\expandafter\def\csname cvlo@ext1.ext1|det_default|perth|chatterbox|P3\endcsname{0.869}
\expandafter\def\csname cvhi@ext1.ext1|det_default|perth|chatterbox|P3\endcsname{0.956}
\expandafter\def\csname cvn@ext1.ext1|det_default|perth|chatterbox|P3\endcsname{275}
\expandafter\def\csname cvd@ext1.ext1|det_default|perth|chatterbox|P3\endcsname{300}
\expandafter\def\csname cv@ext1.ext1|det_default|perth|chatterbox|P3+A\endcsname{0.577}
\expandafter\def\csname cvlo@ext1.ext1|det_default|perth|chatterbox|P3+A\endcsname{0.495}
\expandafter\def\csname cvhi@ext1.ext1|det_default|perth|chatterbox|P3+A\endcsname{0.656}
\expandafter\def\csname cvn@ext1.ext1|det_default|perth|chatterbox|P3+A\endcsname{173}
\expandafter\def\csname cvd@ext1.ext1|det_default|perth|chatterbox|P3+A\endcsname{300}
\expandafter\def\csname cv@ext1.ext1|det_default|perth|chatterbox|P4a\endcsname{0.213}
\expandafter\def\csname cvlo@ext1.ext1|det_default|perth|chatterbox|P4a\endcsname{0.144}
\expandafter\def\csname cvhi@ext1.ext1|det_default|perth|chatterbox|P4a\endcsname{0.284}
\expandafter\def\csname cvn@ext1.ext1|det_default|perth|chatterbox|P4a\endcsname{64}
\expandafter\def\csname cvd@ext1.ext1|det_default|perth|chatterbox|P4a\endcsname{300}
\expandafter\def\csname cv@ext1.ext1|det_default|perth|chatterbox|P4a+A\endcsname{0.0433}
\expandafter\def\csname cvlo@ext1.ext1|det_default|perth|chatterbox|P4a+A\endcsname{0.0201}
\expandafter\def\csname cvhi@ext1.ext1|det_default|perth|chatterbox|P4a+A\endcsname{0.0673}
\expandafter\def\csname cvn@ext1.ext1|det_default|perth|chatterbox|P4a+A\endcsname{13}
\expandafter\def\csname cvd@ext1.ext1|det_default|perth|chatterbox|P4a+A\endcsname{300}
\expandafter\def\csname cv@ext1.ext1|det_default|perth|chatterbox|clean\endcsname{1}
\expandafter\def\csname cvlo@ext1.ext1|det_default|perth|chatterbox|clean\endcsname{1}
\expandafter\def\csname cvhi@ext1.ext1|det_default|perth|chatterbox|clean\endcsname{1}
\expandafter\def\csname cvn@ext1.ext1|det_default|perth|chatterbox|clean\endcsname{300}
\expandafter\def\csname cvd@ext1.ext1|det_default|perth|chatterbox|clean\endcsname{300}
\expandafter\def\csname cv@ext1.ext1|det_default|perth|cosyvoice2|C0\endcsname{1}
\expandafter\def\csname cvlo@ext1.ext1|det_default|perth|cosyvoice2|C0\endcsname{1}
\expandafter\def\csname cvhi@ext1.ext1|det_default|perth|cosyvoice2|C0\endcsname{1}
\expandafter\def\csname cvn@ext1.ext1|det_default|perth|cosyvoice2|C0\endcsname{300}
\expandafter\def\csname cvd@ext1.ext1|det_default|perth|cosyvoice2|C0\endcsname{300}
\expandafter\def\csname cv@ext1.ext1|det_default|perth|cosyvoice2|C1b\endcsname{1}
\expandafter\def\csname cvlo@ext1.ext1|det_default|perth|cosyvoice2|C1b\endcsname{1}
\expandafter\def\csname cvhi@ext1.ext1|det_default|perth|cosyvoice2|C1b\endcsname{1}
\expandafter\def\csname cvn@ext1.ext1|det_default|perth|cosyvoice2|C1b\endcsname{300}
\expandafter\def\csname cvd@ext1.ext1|det_default|perth|cosyvoice2|C1b\endcsname{300}
\expandafter\def\csname cv@ext1.ext1|det_default|perth|cosyvoice2|P1\endcsname{1}
\expandafter\def\csname cvlo@ext1.ext1|det_default|perth|cosyvoice2|P1\endcsname{1}
\expandafter\def\csname cvhi@ext1.ext1|det_default|perth|cosyvoice2|P1\endcsname{1}
\expandafter\def\csname cvn@ext1.ext1|det_default|perth|cosyvoice2|P1\endcsname{300}
\expandafter\def\csname cvd@ext1.ext1|det_default|perth|cosyvoice2|P1\endcsname{300}
\expandafter\def\csname cv@ext1.ext1|det_default|perth|cosyvoice2|P1+A\endcsname{0.953}
\expandafter\def\csname cvlo@ext1.ext1|det_default|perth|cosyvoice2|P1+A\endcsname{0.927}
\expandafter\def\csname cvhi@ext1.ext1|det_default|perth|cosyvoice2|P1+A\endcsname{0.977}
\expandafter\def\csname cvn@ext1.ext1|det_default|perth|cosyvoice2|P1+A\endcsname{286}
\expandafter\def\csname cvd@ext1.ext1|det_default|perth|cosyvoice2|P1+A\endcsname{300}
\expandafter\def\csname cv@ext1.ext1|det_default|perth|cosyvoice2|P2\endcsname{0.963}
\expandafter\def\csname cvlo@ext1.ext1|det_default|perth|cosyvoice2|P2\endcsname{0.942}
\expandafter\def\csname cvhi@ext1.ext1|det_default|perth|cosyvoice2|P2\endcsname{0.983}
\expandafter\def\csname cvn@ext1.ext1|det_default|perth|cosyvoice2|P2\endcsname{289}
\expandafter\def\csname cvd@ext1.ext1|det_default|perth|cosyvoice2|P2\endcsname{300}
\expandafter\def\csname cv@ext1.ext1|det_default|perth|cosyvoice2|P2+A\endcsname{0.843}
\expandafter\def\csname cvlo@ext1.ext1|det_default|perth|cosyvoice2|P2+A\endcsname{0.794}
\expandafter\def\csname cvhi@ext1.ext1|det_default|perth|cosyvoice2|P2+A\endcsname{0.889}
\expandafter\def\csname cvn@ext1.ext1|det_default|perth|cosyvoice2|P2+A\endcsname{253}
\expandafter\def\csname cvd@ext1.ext1|det_default|perth|cosyvoice2|P2+A\endcsname{300}
\expandafter\def\csname cv@ext1.ext1|det_default|perth|cosyvoice2|P3\endcsname{0.867}
\expandafter\def\csname cvlo@ext1.ext1|det_default|perth|cosyvoice2|P3\endcsname{0.813}
\expandafter\def\csname cvhi@ext1.ext1|det_default|perth|cosyvoice2|P3\endcsname{0.917}
\expandafter\def\csname cvn@ext1.ext1|det_default|perth|cosyvoice2|P3\endcsname{260}
\expandafter\def\csname cvd@ext1.ext1|det_default|perth|cosyvoice2|P3\endcsname{300}
\expandafter\def\csname cv@ext1.ext1|det_default|perth|cosyvoice2|P3+A\endcsname{0.547}
\expandafter\def\csname cvlo@ext1.ext1|det_default|perth|cosyvoice2|P3+A\endcsname{0.461}
\expandafter\def\csname cvhi@ext1.ext1|det_default|perth|cosyvoice2|P3+A\endcsname{0.63}
\expandafter\def\csname cvn@ext1.ext1|det_default|perth|cosyvoice2|P3+A\endcsname{164}
\expandafter\def\csname cvd@ext1.ext1|det_default|perth|cosyvoice2|P3+A\endcsname{300}
\expandafter\def\csname cv@ext1.ext1|det_default|perth|cosyvoice2|P4a\endcsname{0.0967}
\expandafter\def\csname cvlo@ext1.ext1|det_default|perth|cosyvoice2|P4a\endcsname{0.0557}
\expandafter\def\csname cvhi@ext1.ext1|det_default|perth|cosyvoice2|P4a\endcsname{0.142}
\expandafter\def\csname cvn@ext1.ext1|det_default|perth|cosyvoice2|P4a\endcsname{29}
\expandafter\def\csname cvd@ext1.ext1|det_default|perth|cosyvoice2|P4a\endcsname{300}
\expandafter\def\csname cv@ext1.ext1|det_default|perth|cosyvoice2|P4a+A\endcsname{0.0367}
\expandafter\def\csname cvlo@ext1.ext1|det_default|perth|cosyvoice2|P4a+A\endcsname{0.0099}
\expandafter\def\csname cvhi@ext1.ext1|det_default|perth|cosyvoice2|P4a+A\endcsname{0.0741}
\expandafter\def\csname cvn@ext1.ext1|det_default|perth|cosyvoice2|P4a+A\endcsname{11}
\expandafter\def\csname cvd@ext1.ext1|det_default|perth|cosyvoice2|P4a+A\endcsname{300}
\expandafter\def\csname cv@ext1.ext1|det_default|perth|cosyvoice2|clean\endcsname{1}
\expandafter\def\csname cvlo@ext1.ext1|det_default|perth|cosyvoice2|clean\endcsname{1}
\expandafter\def\csname cvhi@ext1.ext1|det_default|perth|cosyvoice2|clean\endcsname{1}
\expandafter\def\csname cvn@ext1.ext1|det_default|perth|cosyvoice2|clean\endcsname{300}
\expandafter\def\csname cvd@ext1.ext1|det_default|perth|cosyvoice2|clean\endcsname{300}
\expandafter\def\csname cv@ext1.ext1|det_default|perth|f5tts|C0\endcsname{1}
\expandafter\def\csname cvlo@ext1.ext1|det_default|perth|f5tts|C0\endcsname{1}
\expandafter\def\csname cvhi@ext1.ext1|det_default|perth|f5tts|C0\endcsname{1}
\expandafter\def\csname cvn@ext1.ext1|det_default|perth|f5tts|C0\endcsname{298}
\expandafter\def\csname cvd@ext1.ext1|det_default|perth|f5tts|C0\endcsname{298}
\expandafter\def\csname cv@ext1.ext1|det_default|perth|f5tts|C1b\endcsname{0.997}
\expandafter\def\csname cvlo@ext1.ext1|det_default|perth|f5tts|C1b\endcsname{0.99}
\expandafter\def\csname cvhi@ext1.ext1|det_default|perth|f5tts|C1b\endcsname{1}
\expandafter\def\csname cvn@ext1.ext1|det_default|perth|f5tts|C1b\endcsname{297}
\expandafter\def\csname cvd@ext1.ext1|det_default|perth|f5tts|C1b\endcsname{298}
\expandafter\def\csname cv@ext1.ext1|det_default|perth|f5tts|P1\endcsname{0.909}
\expandafter\def\csname cvlo@ext1.ext1|det_default|perth|f5tts|P1\endcsname{0.874}
\expandafter\def\csname cvhi@ext1.ext1|det_default|perth|f5tts|P1\endcsname{0.943}
\expandafter\def\csname cvn@ext1.ext1|det_default|perth|f5tts|P1\endcsname{271}
\expandafter\def\csname cvd@ext1.ext1|det_default|perth|f5tts|P1\endcsname{298}
\expandafter\def\csname cv@ext1.ext1|det_default|perth|f5tts|P1+A\endcsname{0.799}
\expandafter\def\csname cvlo@ext1.ext1|det_default|perth|f5tts|P1+A\endcsname{0.744}
\expandafter\def\csname cvhi@ext1.ext1|det_default|perth|f5tts|P1+A\endcsname{0.848}
\expandafter\def\csname cvn@ext1.ext1|det_default|perth|f5tts|P1+A\endcsname{238}
\expandafter\def\csname cvd@ext1.ext1|det_default|perth|f5tts|P1+A\endcsname{298}
\expandafter\def\csname cv@ext1.ext1|det_default|perth|f5tts|P2\endcsname{0.607}
\expandafter\def\csname cvlo@ext1.ext1|det_default|perth|f5tts|P2\endcsname{0.544}
\expandafter\def\csname cvhi@ext1.ext1|det_default|perth|f5tts|P2\endcsname{0.669}
\expandafter\def\csname cvn@ext1.ext1|det_default|perth|f5tts|P2\endcsname{181}
\expandafter\def\csname cvd@ext1.ext1|det_default|perth|f5tts|P2\endcsname{298}
\expandafter\def\csname cv@ext1.ext1|det_default|perth|f5tts|P2+A\endcsname{0.399}
\expandafter\def\csname cvlo@ext1.ext1|det_default|perth|f5tts|P2+A\endcsname{0.329}
\expandafter\def\csname cvhi@ext1.ext1|det_default|perth|f5tts|P2+A\endcsname{0.47}
\expandafter\def\csname cvn@ext1.ext1|det_default|perth|f5tts|P2+A\endcsname{119}
\expandafter\def\csname cvd@ext1.ext1|det_default|perth|f5tts|P2+A\endcsname{298}
\expandafter\def\csname cv@ext1.ext1|det_default|perth|f5tts|P3\endcsname{0.819}
\expandafter\def\csname cvlo@ext1.ext1|det_default|perth|f5tts|P3\endcsname{0.754}
\expandafter\def\csname cvhi@ext1.ext1|det_default|perth|f5tts|P3\endcsname{0.88}
\expandafter\def\csname cvn@ext1.ext1|det_default|perth|f5tts|P3\endcsname{244}
\expandafter\def\csname cvd@ext1.ext1|det_default|perth|f5tts|P3\endcsname{298}
\expandafter\def\csname cv@ext1.ext1|det_default|perth|f5tts|P3+A\endcsname{0.473}
\expandafter\def\csname cvlo@ext1.ext1|det_default|perth|f5tts|P3+A\endcsname{0.391}
\expandafter\def\csname cvhi@ext1.ext1|det_default|perth|f5tts|P3+A\endcsname{0.556}
\expandafter\def\csname cvn@ext1.ext1|det_default|perth|f5tts|P3+A\endcsname{141}
\expandafter\def\csname cvd@ext1.ext1|det_default|perth|f5tts|P3+A\endcsname{298}
\expandafter\def\csname cv@ext1.ext1|det_default|perth|f5tts|P4a\endcsname{0.228}
\expandafter\def\csname cvlo@ext1.ext1|det_default|perth|f5tts|P4a\endcsname{0.154}
\expandafter\def\csname cvhi@ext1.ext1|det_default|perth|f5tts|P4a\endcsname{0.299}
\expandafter\def\csname cvn@ext1.ext1|det_default|perth|f5tts|P4a\endcsname{68}
\expandafter\def\csname cvd@ext1.ext1|det_default|perth|f5tts|P4a\endcsname{298}
\expandafter\def\csname cv@ext1.ext1|det_default|perth|f5tts|P4a+A\endcsname{0.107}
\expandafter\def\csname cvlo@ext1.ext1|det_default|perth|f5tts|P4a+A\endcsname{0.057}
\expandafter\def\csname cvhi@ext1.ext1|det_default|perth|f5tts|P4a+A\endcsname{0.162}
\expandafter\def\csname cvn@ext1.ext1|det_default|perth|f5tts|P4a+A\endcsname{32}
\expandafter\def\csname cvd@ext1.ext1|det_default|perth|f5tts|P4a+A\endcsname{298}
\expandafter\def\csname cv@ext1.ext1|det_default|perth|f5tts|clean\endcsname{1}
\expandafter\def\csname cvlo@ext1.ext1|det_default|perth|f5tts|clean\endcsname{1}
\expandafter\def\csname cvhi@ext1.ext1|det_default|perth|f5tts|clean\endcsname{1}
\expandafter\def\csname cvn@ext1.ext1|det_default|perth|f5tts|clean\endcsname{298}
\expandafter\def\csname cvd@ext1.ext1|det_default|perth|f5tts|clean\endcsname{298}
\expandafter\def\csname cv@ext1.ext1|det_default|timbre|chatterbox|C0\endcsname{1}
\expandafter\def\csname cvlo@ext1.ext1|det_default|timbre|chatterbox|C0\endcsname{1}
\expandafter\def\csname cvhi@ext1.ext1|det_default|timbre|chatterbox|C0\endcsname{1}
\expandafter\def\csname cvn@ext1.ext1|det_default|timbre|chatterbox|C0\endcsname{300}
\expandafter\def\csname cvd@ext1.ext1|det_default|timbre|chatterbox|C0\endcsname{300}
\expandafter\def\csname cv@ext1.ext1|det_default|timbre|chatterbox|C1b\endcsname{0.807}
\expandafter\def\csname cvlo@ext1.ext1|det_default|timbre|chatterbox|C1b\endcsname{0.768}
\expandafter\def\csname cvhi@ext1.ext1|det_default|timbre|chatterbox|C1b\endcsname{0.845}
\expandafter\def\csname cvn@ext1.ext1|det_default|timbre|chatterbox|C1b\endcsname{242}
\expandafter\def\csname cvd@ext1.ext1|det_default|timbre|chatterbox|C1b\endcsname{300}
\expandafter\def\csname cv@ext1.ext1|det_default|timbre|chatterbox|P1\endcsname{0.997}
\expandafter\def\csname cvlo@ext1.ext1|det_default|timbre|chatterbox|P1\endcsname{0.99}
\expandafter\def\csname cvhi@ext1.ext1|det_default|timbre|chatterbox|P1\endcsname{1}
\expandafter\def\csname cvn@ext1.ext1|det_default|timbre|chatterbox|P1\endcsname{299}
\expandafter\def\csname cvd@ext1.ext1|det_default|timbre|chatterbox|P1\endcsname{300}
\expandafter\def\csname cv@ext1.ext1|det_default|timbre|chatterbox|P1+A\endcsname{0.957}
\expandafter\def\csname cvlo@ext1.ext1|det_default|timbre|chatterbox|P1+A\endcsname{0.933}
\expandafter\def\csname cvhi@ext1.ext1|det_default|timbre|chatterbox|P1+A\endcsname{0.98}
\expandafter\def\csname cvn@ext1.ext1|det_default|timbre|chatterbox|P1+A\endcsname{287}
\expandafter\def\csname cvd@ext1.ext1|det_default|timbre|chatterbox|P1+A\endcsname{300}
\expandafter\def\csname cv@ext1.ext1|det_default|timbre|chatterbox|P2\endcsname{0.92}
\expandafter\def\csname cvlo@ext1.ext1|det_default|timbre|chatterbox|P2\endcsname{0.886}
\expandafter\def\csname cvhi@ext1.ext1|det_default|timbre|chatterbox|P2\endcsname{0.953}
\expandafter\def\csname cvn@ext1.ext1|det_default|timbre|chatterbox|P2\endcsname{276}
\expandafter\def\csname cvd@ext1.ext1|det_default|timbre|chatterbox|P2\endcsname{300}
\expandafter\def\csname cv@ext1.ext1|det_default|timbre|chatterbox|P2+A\endcsname{0.81}
\expandafter\def\csname cvlo@ext1.ext1|det_default|timbre|chatterbox|P2+A\endcsname{0.763}
\expandafter\def\csname cvhi@ext1.ext1|det_default|timbre|chatterbox|P2+A\endcsname{0.854}
\expandafter\def\csname cvn@ext1.ext1|det_default|timbre|chatterbox|P2+A\endcsname{243}
\expandafter\def\csname cvd@ext1.ext1|det_default|timbre|chatterbox|P2+A\endcsname{300}
\expandafter\def\csname cv@ext1.ext1|det_default|timbre|chatterbox|P3\endcsname{0.337}
\expandafter\def\csname cvlo@ext1.ext1|det_default|timbre|chatterbox|P3\endcsname{0.274}
\expandafter\def\csname cvhi@ext1.ext1|det_default|timbre|chatterbox|P3\endcsname{0.399}
\expandafter\def\csname cvn@ext1.ext1|det_default|timbre|chatterbox|P3\endcsname{101}
\expandafter\def\csname cvd@ext1.ext1|det_default|timbre|chatterbox|P3\endcsname{300}
\expandafter\def\csname cv@ext1.ext1|det_default|timbre|chatterbox|P3+A\endcsname{0.203}
\expandafter\def\csname cvlo@ext1.ext1|det_default|timbre|chatterbox|P3+A\endcsname{0.162}
\expandafter\def\csname cvhi@ext1.ext1|det_default|timbre|chatterbox|P3+A\endcsname{0.246}
\expandafter\def\csname cvn@ext1.ext1|det_default|timbre|chatterbox|P3+A\endcsname{61}
\expandafter\def\csname cvd@ext1.ext1|det_default|timbre|chatterbox|P3+A\endcsname{300}
\expandafter\def\csname cv@ext1.ext1|det_default|timbre|chatterbox|P4a\endcsname{0.08}
\expandafter\def\csname cvlo@ext1.ext1|det_default|timbre|chatterbox|P4a\endcsname{0.0503}
\expandafter\def\csname cvhi@ext1.ext1|det_default|timbre|chatterbox|P4a\endcsname{0.112}
\expandafter\def\csname cvn@ext1.ext1|det_default|timbre|chatterbox|P4a\endcsname{24}
\expandafter\def\csname cvd@ext1.ext1|det_default|timbre|chatterbox|P4a\endcsname{300}
\expandafter\def\csname cv@ext1.ext1|det_default|timbre|chatterbox|P4a+A\endcsname{0.03}
\expandafter\def\csname cvlo@ext1.ext1|det_default|timbre|chatterbox|P4a+A\endcsname{0.0132}
\expandafter\def\csname cvhi@ext1.ext1|det_default|timbre|chatterbox|P4a+A\endcsname{0.0493}
\expandafter\def\csname cvn@ext1.ext1|det_default|timbre|chatterbox|P4a+A\endcsname{9}
\expandafter\def\csname cvd@ext1.ext1|det_default|timbre|chatterbox|P4a+A\endcsname{300}
\expandafter\def\csname cv@ext1.ext1|det_default|timbre|chatterbox|clean\endcsname{1}
\expandafter\def\csname cvlo@ext1.ext1|det_default|timbre|chatterbox|clean\endcsname{1}
\expandafter\def\csname cvhi@ext1.ext1|det_default|timbre|chatterbox|clean\endcsname{1}
\expandafter\def\csname cvn@ext1.ext1|det_default|timbre|chatterbox|clean\endcsname{300}
\expandafter\def\csname cvd@ext1.ext1|det_default|timbre|chatterbox|clean\endcsname{300}
\expandafter\def\csname cv@ext1.ext1|det_default|timbre|cosyvoice2|C0\endcsname{1}
\expandafter\def\csname cvlo@ext1.ext1|det_default|timbre|cosyvoice2|C0\endcsname{1}
\expandafter\def\csname cvhi@ext1.ext1|det_default|timbre|cosyvoice2|C0\endcsname{1}
\expandafter\def\csname cvn@ext1.ext1|det_default|timbre|cosyvoice2|C0\endcsname{300}
\expandafter\def\csname cvd@ext1.ext1|det_default|timbre|cosyvoice2|C0\endcsname{300}
\expandafter\def\csname cv@ext1.ext1|det_default|timbre|cosyvoice2|C1b\endcsname{0.813}
\expandafter\def\csname cvlo@ext1.ext1|det_default|timbre|cosyvoice2|C1b\endcsname{0.773}
\expandafter\def\csname cvhi@ext1.ext1|det_default|timbre|cosyvoice2|C1b\endcsname{0.853}
\expandafter\def\csname cvn@ext1.ext1|det_default|timbre|cosyvoice2|C1b\endcsname{244}
\expandafter\def\csname cvd@ext1.ext1|det_default|timbre|cosyvoice2|C1b\endcsname{300}
\expandafter\def\csname cv@ext1.ext1|det_default|timbre|cosyvoice2|P1\endcsname{0.98}
\expandafter\def\csname cvlo@ext1.ext1|det_default|timbre|cosyvoice2|P1\endcsname{0.963}
\expandafter\def\csname cvhi@ext1.ext1|det_default|timbre|cosyvoice2|P1\endcsname{0.997}
\expandafter\def\csname cvn@ext1.ext1|det_default|timbre|cosyvoice2|P1\endcsname{294}
\expandafter\def\csname cvd@ext1.ext1|det_default|timbre|cosyvoice2|P1\endcsname{300}
\expandafter\def\csname cv@ext1.ext1|det_default|timbre|cosyvoice2|P1+A\endcsname{0.967}
\expandafter\def\csname cvlo@ext1.ext1|det_default|timbre|cosyvoice2|P1+A\endcsname{0.948}
\expandafter\def\csname cvhi@ext1.ext1|det_default|timbre|cosyvoice2|P1+A\endcsname{0.983}
\expandafter\def\csname cvn@ext1.ext1|det_default|timbre|cosyvoice2|P1+A\endcsname{290}
\expandafter\def\csname cvd@ext1.ext1|det_default|timbre|cosyvoice2|P1+A\endcsname{300}
\expandafter\def\csname cv@ext1.ext1|det_default|timbre|cosyvoice2|P2\endcsname{0.897}
\expandafter\def\csname cvlo@ext1.ext1|det_default|timbre|cosyvoice2|P2\endcsname{0.861}
\expandafter\def\csname cvhi@ext1.ext1|det_default|timbre|cosyvoice2|P2\endcsname{0.933}
\expandafter\def\csname cvn@ext1.ext1|det_default|timbre|cosyvoice2|P2\endcsname{269}
\expandafter\def\csname cvd@ext1.ext1|det_default|timbre|cosyvoice2|P2\endcsname{300}
\expandafter\def\csname cv@ext1.ext1|det_default|timbre|cosyvoice2|P2+A\endcsname{0.87}
\expandafter\def\csname cvlo@ext1.ext1|det_default|timbre|cosyvoice2|P2+A\endcsname{0.832}
\expandafter\def\csname cvhi@ext1.ext1|det_default|timbre|cosyvoice2|P2+A\endcsname{0.907}
\expandafter\def\csname cvn@ext1.ext1|det_default|timbre|cosyvoice2|P2+A\endcsname{261}
\expandafter\def\csname cvd@ext1.ext1|det_default|timbre|cosyvoice2|P2+A\endcsname{300}
\expandafter\def\csname cv@ext1.ext1|det_default|timbre|cosyvoice2|P3\endcsname{0.38}
\expandafter\def\csname cvlo@ext1.ext1|det_default|timbre|cosyvoice2|P3\endcsname{0.319}
\expandafter\def\csname cvhi@ext1.ext1|det_default|timbre|cosyvoice2|P3\endcsname{0.444}
\expandafter\def\csname cvn@ext1.ext1|det_default|timbre|cosyvoice2|P3\endcsname{114}
\expandafter\def\csname cvd@ext1.ext1|det_default|timbre|cosyvoice2|P3\endcsname{300}
\expandafter\def\csname cv@ext1.ext1|det_default|timbre|cosyvoice2|P3+A\endcsname{0.227}
\expandafter\def\csname cvlo@ext1.ext1|det_default|timbre|cosyvoice2|P3+A\endcsname{0.18}
\expandafter\def\csname cvhi@ext1.ext1|det_default|timbre|cosyvoice2|P3+A\endcsname{0.274}
\expandafter\def\csname cvn@ext1.ext1|det_default|timbre|cosyvoice2|P3+A\endcsname{68}
\expandafter\def\csname cvd@ext1.ext1|det_default|timbre|cosyvoice2|P3+A\endcsname{300}
\expandafter\def\csname cv@ext1.ext1|det_default|timbre|cosyvoice2|P4a\endcsname{0.08}
\expandafter\def\csname cvlo@ext1.ext1|det_default|timbre|cosyvoice2|P4a\endcsname{0.0493}
\expandafter\def\csname cvhi@ext1.ext1|det_default|timbre|cosyvoice2|P4a\endcsname{0.113}
\expandafter\def\csname cvn@ext1.ext1|det_default|timbre|cosyvoice2|P4a\endcsname{24}
\expandafter\def\csname cvd@ext1.ext1|det_default|timbre|cosyvoice2|P4a\endcsname{300}
\expandafter\def\csname cv@ext1.ext1|det_default|timbre|cosyvoice2|P4a+A\endcsname{0.0433}
\expandafter\def\csname cvlo@ext1.ext1|det_default|timbre|cosyvoice2|P4a+A\endcsname{0.0201}
\expandafter\def\csname cvhi@ext1.ext1|det_default|timbre|cosyvoice2|P4a+A\endcsname{0.0671}
\expandafter\def\csname cvn@ext1.ext1|det_default|timbre|cosyvoice2|P4a+A\endcsname{13}
\expandafter\def\csname cvd@ext1.ext1|det_default|timbre|cosyvoice2|P4a+A\endcsname{300}
\expandafter\def\csname cv@ext1.ext1|det_default|timbre|cosyvoice2|clean\endcsname{1}
\expandafter\def\csname cvlo@ext1.ext1|det_default|timbre|cosyvoice2|clean\endcsname{1}
\expandafter\def\csname cvhi@ext1.ext1|det_default|timbre|cosyvoice2|clean\endcsname{1}
\expandafter\def\csname cvn@ext1.ext1|det_default|timbre|cosyvoice2|clean\endcsname{300}
\expandafter\def\csname cvd@ext1.ext1|det_default|timbre|cosyvoice2|clean\endcsname{300}
\expandafter\def\csname cv@ext1.ext1|det_default|timbre|f5tts|C0\endcsname{1}
\expandafter\def\csname cvlo@ext1.ext1|det_default|timbre|f5tts|C0\endcsname{1}
\expandafter\def\csname cvhi@ext1.ext1|det_default|timbre|f5tts|C0\endcsname{1}
\expandafter\def\csname cvn@ext1.ext1|det_default|timbre|f5tts|C0\endcsname{298}
\expandafter\def\csname cvd@ext1.ext1|det_default|timbre|f5tts|C0\endcsname{298}
\expandafter\def\csname cv@ext1.ext1|det_default|timbre|f5tts|C1b\endcsname{0.819}
\expandafter\def\csname cvlo@ext1.ext1|det_default|timbre|f5tts|C1b\endcsname{0.779}
\expandafter\def\csname cvhi@ext1.ext1|det_default|timbre|f5tts|C1b\endcsname{0.856}
\expandafter\def\csname cvn@ext1.ext1|det_default|timbre|f5tts|C1b\endcsname{244}
\expandafter\def\csname cvd@ext1.ext1|det_default|timbre|f5tts|C1b\endcsname{298}
\expandafter\def\csname cv@ext1.ext1|det_default|timbre|f5tts|P1\endcsname{0.977}
\expandafter\def\csname cvlo@ext1.ext1|det_default|timbre|f5tts|P1\endcsname{0.959}
\expandafter\def\csname cvhi@ext1.ext1|det_default|timbre|f5tts|P1\endcsname{0.993}
\expandafter\def\csname cvn@ext1.ext1|det_default|timbre|f5tts|P1\endcsname{291}
\expandafter\def\csname cvd@ext1.ext1|det_default|timbre|f5tts|P1\endcsname{298}
\expandafter\def\csname cv@ext1.ext1|det_default|timbre|f5tts|P1+A\endcsname{0.936}
\expandafter\def\csname cvlo@ext1.ext1|det_default|timbre|f5tts|P1+A\endcsname{0.907}
\expandafter\def\csname cvhi@ext1.ext1|det_default|timbre|f5tts|P1+A\endcsname{0.963}
\expandafter\def\csname cvn@ext1.ext1|det_default|timbre|f5tts|P1+A\endcsname{279}
\expandafter\def\csname cvd@ext1.ext1|det_default|timbre|f5tts|P1+A\endcsname{298}
\expandafter\def\csname cv@ext1.ext1|det_default|timbre|f5tts|P2\endcsname{0.819}
\expandafter\def\csname cvlo@ext1.ext1|det_default|timbre|f5tts|P2\endcsname{0.773}
\expandafter\def\csname cvhi@ext1.ext1|det_default|timbre|f5tts|P2\endcsname{0.862}
\expandafter\def\csname cvn@ext1.ext1|det_default|timbre|f5tts|P2\endcsname{244}
\expandafter\def\csname cvd@ext1.ext1|det_default|timbre|f5tts|P2\endcsname{298}
\expandafter\def\csname cv@ext1.ext1|det_default|timbre|f5tts|P2+A\endcsname{0.735}
\expandafter\def\csname cvlo@ext1.ext1|det_default|timbre|f5tts|P2+A\endcsname{0.675}
\expandafter\def\csname cvhi@ext1.ext1|det_default|timbre|f5tts|P2+A\endcsname{0.79}
\expandafter\def\csname cvn@ext1.ext1|det_default|timbre|f5tts|P2+A\endcsname{219}
\expandafter\def\csname cvd@ext1.ext1|det_default|timbre|f5tts|P2+A\endcsname{298}
\expandafter\def\csname cv@ext1.ext1|det_default|timbre|f5tts|P3\endcsname{0.305}
\expandafter\def\csname cvlo@ext1.ext1|det_default|timbre|f5tts|P3\endcsname{0.244}
\expandafter\def\csname cvhi@ext1.ext1|det_default|timbre|f5tts|P3\endcsname{0.368}
\expandafter\def\csname cvn@ext1.ext1|det_default|timbre|f5tts|P3\endcsname{91}
\expandafter\def\csname cvd@ext1.ext1|det_default|timbre|f5tts|P3\endcsname{298}
\expandafter\def\csname cv@ext1.ext1|det_default|timbre|f5tts|P3+A\endcsname{0.181}
\expandafter\def\csname cvlo@ext1.ext1|det_default|timbre|f5tts|P3+A\endcsname{0.128}
\expandafter\def\csname cvhi@ext1.ext1|det_default|timbre|f5tts|P3+A\endcsname{0.234}
\expandafter\def\csname cvn@ext1.ext1|det_default|timbre|f5tts|P3+A\endcsname{54}
\expandafter\def\csname cvd@ext1.ext1|det_default|timbre|f5tts|P3+A\endcsname{298}
\expandafter\def\csname cv@ext1.ext1|det_default|timbre|f5tts|P4a\endcsname{0.0738}
\expandafter\def\csname cvlo@ext1.ext1|det_default|timbre|f5tts|P4a\endcsname{0.0438}
\expandafter\def\csname cvhi@ext1.ext1|det_default|timbre|f5tts|P4a\endcsname{0.106}
\expandafter\def\csname cvn@ext1.ext1|det_default|timbre|f5tts|P4a\endcsname{22}
\expandafter\def\csname cvd@ext1.ext1|det_default|timbre|f5tts|P4a\endcsname{298}
\expandafter\def\csname cv@ext1.ext1|det_default|timbre|f5tts|P4a+A\endcsname{0.047}
\expandafter\def\csname cvlo@ext1.ext1|det_default|timbre|f5tts|P4a+A\endcsname{0.024}
\expandafter\def\csname cvhi@ext1.ext1|det_default|timbre|f5tts|P4a+A\endcsname{0.0729}
\expandafter\def\csname cvn@ext1.ext1|det_default|timbre|f5tts|P4a+A\endcsname{14}
\expandafter\def\csname cvd@ext1.ext1|det_default|timbre|f5tts|P4a+A\endcsname{298}
\expandafter\def\csname cv@ext1.ext1|det_default|timbre|f5tts|clean\endcsname{1}
\expandafter\def\csname cvlo@ext1.ext1|det_default|timbre|f5tts|clean\endcsname{1}
\expandafter\def\csname cvhi@ext1.ext1|det_default|timbre|f5tts|clean\endcsname{1}
\expandafter\def\csname cvn@ext1.ext1|det_default|timbre|f5tts|clean\endcsname{298}
\expandafter\def\csname cvd@ext1.ext1|det_default|timbre|f5tts|clean\endcsname{298}
\expandafter\def\csname cv@ext1.ext1|neg_accept_calibrated|audioseal_base|payload16|chatterbox|C0\endcsname{0}
\expandafter\def\csname cvn@ext1.ext1|neg_accept_calibrated|audioseal_base|payload16|chatterbox|C0\endcsname{0}
\expandafter\def\csname cvd@ext1.ext1|neg_accept_calibrated|audioseal_base|payload16|chatterbox|C0\endcsname{300}
\expandafter\def\csname cv@ext1.ext1|neg_accept_calibrated|audioseal_base|payload16|chatterbox|P1\endcsname{0}
\expandafter\def\csname cvn@ext1.ext1|neg_accept_calibrated|audioseal_base|payload16|chatterbox|P1\endcsname{0}
\expandafter\def\csname cvd@ext1.ext1|neg_accept_calibrated|audioseal_base|payload16|chatterbox|P1\endcsname{300}
\expandafter\def\csname cv@ext1.ext1|neg_accept_calibrated|audioseal_base|payload16|chatterbox|P1+A\endcsname{0}
\expandafter\def\csname cvn@ext1.ext1|neg_accept_calibrated|audioseal_base|payload16|chatterbox|P1+A\endcsname{0}
\expandafter\def\csname cvd@ext1.ext1|neg_accept_calibrated|audioseal_base|payload16|chatterbox|P1+A\endcsname{300}
\expandafter\def\csname cv@ext1.ext1|neg_accept_calibrated|audioseal_base|payload16|chatterbox|P2\endcsname{0}
\expandafter\def\csname cvn@ext1.ext1|neg_accept_calibrated|audioseal_base|payload16|chatterbox|P2\endcsname{0}
\expandafter\def\csname cvd@ext1.ext1|neg_accept_calibrated|audioseal_base|payload16|chatterbox|P2\endcsname{300}
\expandafter\def\csname cv@ext1.ext1|neg_accept_calibrated|audioseal_base|payload16|chatterbox|P2+A\endcsname{0}
\expandafter\def\csname cvn@ext1.ext1|neg_accept_calibrated|audioseal_base|payload16|chatterbox|P2+A\endcsname{0}
\expandafter\def\csname cvd@ext1.ext1|neg_accept_calibrated|audioseal_base|payload16|chatterbox|P2+A\endcsname{300}
\expandafter\def\csname cv@ext1.ext1|neg_accept_calibrated|audioseal_base|payload16|chatterbox|P3\endcsname{0.0033}
\expandafter\def\csname cvn@ext1.ext1|neg_accept_calibrated|audioseal_base|payload16|chatterbox|P3\endcsname{1}
\expandafter\def\csname cvd@ext1.ext1|neg_accept_calibrated|audioseal_base|payload16|chatterbox|P3\endcsname{300}
\expandafter\def\csname cv@ext1.ext1|neg_accept_calibrated|audioseal_base|payload16|chatterbox|P3+A\endcsname{0}
\expandafter\def\csname cvn@ext1.ext1|neg_accept_calibrated|audioseal_base|payload16|chatterbox|P3+A\endcsname{0}
\expandafter\def\csname cvd@ext1.ext1|neg_accept_calibrated|audioseal_base|payload16|chatterbox|P3+A\endcsname{300}
\expandafter\def\csname cv@ext1.ext1|neg_accept_calibrated|audioseal_base|payload16|chatterbox|P4a\endcsname{0}
\expandafter\def\csname cvn@ext1.ext1|neg_accept_calibrated|audioseal_base|payload16|chatterbox|P4a\endcsname{0}
\expandafter\def\csname cvd@ext1.ext1|neg_accept_calibrated|audioseal_base|payload16|chatterbox|P4a\endcsname{300}
\expandafter\def\csname cv@ext1.ext1|neg_accept_calibrated|audioseal_base|payload16|chatterbox|P4a+A\endcsname{0}
\expandafter\def\csname cvn@ext1.ext1|neg_accept_calibrated|audioseal_base|payload16|chatterbox|P4a+A\endcsname{0}
\expandafter\def\csname cvd@ext1.ext1|neg_accept_calibrated|audioseal_base|payload16|chatterbox|P4a+A\endcsname{300}
\expandafter\def\csname cv@ext1.ext1|neg_accept_calibrated|audioseal_base|payload16|cosyvoice2|C0\endcsname{0}
\expandafter\def\csname cvn@ext1.ext1|neg_accept_calibrated|audioseal_base|payload16|cosyvoice2|C0\endcsname{0}
\expandafter\def\csname cvd@ext1.ext1|neg_accept_calibrated|audioseal_base|payload16|cosyvoice2|C0\endcsname{300}
\expandafter\def\csname cv@ext1.ext1|neg_accept_calibrated|audioseal_base|payload16|cosyvoice2|P1\endcsname{0}
\expandafter\def\csname cvn@ext1.ext1|neg_accept_calibrated|audioseal_base|payload16|cosyvoice2|P1\endcsname{0}
\expandafter\def\csname cvd@ext1.ext1|neg_accept_calibrated|audioseal_base|payload16|cosyvoice2|P1\endcsname{300}
\expandafter\def\csname cv@ext1.ext1|neg_accept_calibrated|audioseal_base|payload16|cosyvoice2|P1+A\endcsname{0}
\expandafter\def\csname cvn@ext1.ext1|neg_accept_calibrated|audioseal_base|payload16|cosyvoice2|P1+A\endcsname{0}
\expandafter\def\csname cvd@ext1.ext1|neg_accept_calibrated|audioseal_base|payload16|cosyvoice2|P1+A\endcsname{300}
\expandafter\def\csname cv@ext1.ext1|neg_accept_calibrated|audioseal_base|payload16|cosyvoice2|P2\endcsname{0}
\expandafter\def\csname cvn@ext1.ext1|neg_accept_calibrated|audioseal_base|payload16|cosyvoice2|P2\endcsname{0}
\expandafter\def\csname cvd@ext1.ext1|neg_accept_calibrated|audioseal_base|payload16|cosyvoice2|P2\endcsname{300}
\expandafter\def\csname cv@ext1.ext1|neg_accept_calibrated|audioseal_base|payload16|cosyvoice2|P2+A\endcsname{0}
\expandafter\def\csname cvn@ext1.ext1|neg_accept_calibrated|audioseal_base|payload16|cosyvoice2|P2+A\endcsname{0}
\expandafter\def\csname cvd@ext1.ext1|neg_accept_calibrated|audioseal_base|payload16|cosyvoice2|P2+A\endcsname{300}
\expandafter\def\csname cv@ext1.ext1|neg_accept_calibrated|audioseal_base|payload16|cosyvoice2|P3\endcsname{0}
\expandafter\def\csname cvn@ext1.ext1|neg_accept_calibrated|audioseal_base|payload16|cosyvoice2|P3\endcsname{0}
\expandafter\def\csname cvd@ext1.ext1|neg_accept_calibrated|audioseal_base|payload16|cosyvoice2|P3\endcsname{300}
\expandafter\def\csname cv@ext1.ext1|neg_accept_calibrated|audioseal_base|payload16|cosyvoice2|P3+A\endcsname{0}
\expandafter\def\csname cvn@ext1.ext1|neg_accept_calibrated|audioseal_base|payload16|cosyvoice2|P3+A\endcsname{0}
\expandafter\def\csname cvd@ext1.ext1|neg_accept_calibrated|audioseal_base|payload16|cosyvoice2|P3+A\endcsname{300}
\expandafter\def\csname cv@ext1.ext1|neg_accept_calibrated|audioseal_base|payload16|cosyvoice2|P4a\endcsname{0}
\expandafter\def\csname cvn@ext1.ext1|neg_accept_calibrated|audioseal_base|payload16|cosyvoice2|P4a\endcsname{0}
\expandafter\def\csname cvd@ext1.ext1|neg_accept_calibrated|audioseal_base|payload16|cosyvoice2|P4a\endcsname{300}
\expandafter\def\csname cv@ext1.ext1|neg_accept_calibrated|audioseal_base|payload16|cosyvoice2|P4a+A\endcsname{0}
\expandafter\def\csname cvn@ext1.ext1|neg_accept_calibrated|audioseal_base|payload16|cosyvoice2|P4a+A\endcsname{0}
\expandafter\def\csname cvd@ext1.ext1|neg_accept_calibrated|audioseal_base|payload16|cosyvoice2|P4a+A\endcsname{300}
\expandafter\def\csname cv@ext1.ext1|neg_accept_calibrated|audioseal_base|payload16|f5tts|C0\endcsname{0}
\expandafter\def\csname cvn@ext1.ext1|neg_accept_calibrated|audioseal_base|payload16|f5tts|C0\endcsname{0}
\expandafter\def\csname cvd@ext1.ext1|neg_accept_calibrated|audioseal_base|payload16|f5tts|C0\endcsname{298}
\expandafter\def\csname cv@ext1.ext1|neg_accept_calibrated|audioseal_base|payload16|f5tts|P1\endcsname{0}
\expandafter\def\csname cvn@ext1.ext1|neg_accept_calibrated|audioseal_base|payload16|f5tts|P1\endcsname{0}
\expandafter\def\csname cvd@ext1.ext1|neg_accept_calibrated|audioseal_base|payload16|f5tts|P1\endcsname{298}
\expandafter\def\csname cv@ext1.ext1|neg_accept_calibrated|audioseal_base|payload16|f5tts|P1+A\endcsname{0}
\expandafter\def\csname cvn@ext1.ext1|neg_accept_calibrated|audioseal_base|payload16|f5tts|P1+A\endcsname{0}
\expandafter\def\csname cvd@ext1.ext1|neg_accept_calibrated|audioseal_base|payload16|f5tts|P1+A\endcsname{298}
\expandafter\def\csname cv@ext1.ext1|neg_accept_calibrated|audioseal_base|payload16|f5tts|P2\endcsname{0}
\expandafter\def\csname cvn@ext1.ext1|neg_accept_calibrated|audioseal_base|payload16|f5tts|P2\endcsname{0}
\expandafter\def\csname cvd@ext1.ext1|neg_accept_calibrated|audioseal_base|payload16|f5tts|P2\endcsname{298}
\expandafter\def\csname cv@ext1.ext1|neg_accept_calibrated|audioseal_base|payload16|f5tts|P2+A\endcsname{0}
\expandafter\def\csname cvn@ext1.ext1|neg_accept_calibrated|audioseal_base|payload16|f5tts|P2+A\endcsname{0}
\expandafter\def\csname cvd@ext1.ext1|neg_accept_calibrated|audioseal_base|payload16|f5tts|P2+A\endcsname{298}
\expandafter\def\csname cv@ext1.ext1|neg_accept_calibrated|audioseal_base|payload16|f5tts|P3\endcsname{0.0034}
\expandafter\def\csname cvn@ext1.ext1|neg_accept_calibrated|audioseal_base|payload16|f5tts|P3\endcsname{1}
\expandafter\def\csname cvd@ext1.ext1|neg_accept_calibrated|audioseal_base|payload16|f5tts|P3\endcsname{298}
\expandafter\def\csname cv@ext1.ext1|neg_accept_calibrated|audioseal_base|payload16|f5tts|P3+A\endcsname{0}
\expandafter\def\csname cvn@ext1.ext1|neg_accept_calibrated|audioseal_base|payload16|f5tts|P3+A\endcsname{0}
\expandafter\def\csname cvd@ext1.ext1|neg_accept_calibrated|audioseal_base|payload16|f5tts|P3+A\endcsname{298}
\expandafter\def\csname cv@ext1.ext1|neg_accept_calibrated|audioseal_base|payload16|f5tts|P4a\endcsname{0}
\expandafter\def\csname cvn@ext1.ext1|neg_accept_calibrated|audioseal_base|payload16|f5tts|P4a\endcsname{0}
\expandafter\def\csname cvd@ext1.ext1|neg_accept_calibrated|audioseal_base|payload16|f5tts|P4a\endcsname{298}
\expandafter\def\csname cv@ext1.ext1|neg_accept_calibrated|audioseal_base|payload16|f5tts|P4a+A\endcsname{0}
\expandafter\def\csname cvn@ext1.ext1|neg_accept_calibrated|audioseal_base|payload16|f5tts|P4a+A\endcsname{0}
\expandafter\def\csname cvd@ext1.ext1|neg_accept_calibrated|audioseal_base|payload16|f5tts|P4a+A\endcsname{298}
\expandafter\def\csname cv@ext1.ext1|neg_accept_calibrated|audioseal_base|presence|chatterbox|C0\endcsname{0}
\expandafter\def\csname cvn@ext1.ext1|neg_accept_calibrated|audioseal_base|presence|chatterbox|C0\endcsname{0}
\expandafter\def\csname cvd@ext1.ext1|neg_accept_calibrated|audioseal_base|presence|chatterbox|C0\endcsname{300}
\expandafter\def\csname cv@ext1.ext1|neg_accept_calibrated|audioseal_base|presence|chatterbox|P1\endcsname{0}
\expandafter\def\csname cvn@ext1.ext1|neg_accept_calibrated|audioseal_base|presence|chatterbox|P1\endcsname{0}
\expandafter\def\csname cvd@ext1.ext1|neg_accept_calibrated|audioseal_base|presence|chatterbox|P1\endcsname{300}
\expandafter\def\csname cv@ext1.ext1|neg_accept_calibrated|audioseal_base|presence|chatterbox|P1+A\endcsname{0}
\expandafter\def\csname cvn@ext1.ext1|neg_accept_calibrated|audioseal_base|presence|chatterbox|P1+A\endcsname{0}
\expandafter\def\csname cvd@ext1.ext1|neg_accept_calibrated|audioseal_base|presence|chatterbox|P1+A\endcsname{300}
\expandafter\def\csname cv@ext1.ext1|neg_accept_calibrated|audioseal_base|presence|chatterbox|P2\endcsname{0}
\expandafter\def\csname cvn@ext1.ext1|neg_accept_calibrated|audioseal_base|presence|chatterbox|P2\endcsname{0}
\expandafter\def\csname cvd@ext1.ext1|neg_accept_calibrated|audioseal_base|presence|chatterbox|P2\endcsname{300}
\expandafter\def\csname cv@ext1.ext1|neg_accept_calibrated|audioseal_base|presence|chatterbox|P2+A\endcsname{0}
\expandafter\def\csname cvn@ext1.ext1|neg_accept_calibrated|audioseal_base|presence|chatterbox|P2+A\endcsname{0}
\expandafter\def\csname cvd@ext1.ext1|neg_accept_calibrated|audioseal_base|presence|chatterbox|P2+A\endcsname{300}
\expandafter\def\csname cv@ext1.ext1|neg_accept_calibrated|audioseal_base|presence|chatterbox|P3\endcsname{0}
\expandafter\def\csname cvn@ext1.ext1|neg_accept_calibrated|audioseal_base|presence|chatterbox|P3\endcsname{0}
\expandafter\def\csname cvd@ext1.ext1|neg_accept_calibrated|audioseal_base|presence|chatterbox|P3\endcsname{300}
\expandafter\def\csname cv@ext1.ext1|neg_accept_calibrated|audioseal_base|presence|chatterbox|P3+A\endcsname{0}
\expandafter\def\csname cvn@ext1.ext1|neg_accept_calibrated|audioseal_base|presence|chatterbox|P3+A\endcsname{0}
\expandafter\def\csname cvd@ext1.ext1|neg_accept_calibrated|audioseal_base|presence|chatterbox|P3+A\endcsname{300}
\expandafter\def\csname cv@ext1.ext1|neg_accept_calibrated|audioseal_base|presence|chatterbox|P4a\endcsname{0}
\expandafter\def\csname cvn@ext1.ext1|neg_accept_calibrated|audioseal_base|presence|chatterbox|P4a\endcsname{0}
\expandafter\def\csname cvd@ext1.ext1|neg_accept_calibrated|audioseal_base|presence|chatterbox|P4a\endcsname{300}
\expandafter\def\csname cv@ext1.ext1|neg_accept_calibrated|audioseal_base|presence|chatterbox|P4a+A\endcsname{0}
\expandafter\def\csname cvn@ext1.ext1|neg_accept_calibrated|audioseal_base|presence|chatterbox|P4a+A\endcsname{0}
\expandafter\def\csname cvd@ext1.ext1|neg_accept_calibrated|audioseal_base|presence|chatterbox|P4a+A\endcsname{300}
\expandafter\def\csname cv@ext1.ext1|neg_accept_calibrated|audioseal_base|presence|cosyvoice2|C0\endcsname{0}
\expandafter\def\csname cvn@ext1.ext1|neg_accept_calibrated|audioseal_base|presence|cosyvoice2|C0\endcsname{0}
\expandafter\def\csname cvd@ext1.ext1|neg_accept_calibrated|audioseal_base|presence|cosyvoice2|C0\endcsname{300}
\expandafter\def\csname cv@ext1.ext1|neg_accept_calibrated|audioseal_base|presence|cosyvoice2|P1\endcsname{0}
\expandafter\def\csname cvn@ext1.ext1|neg_accept_calibrated|audioseal_base|presence|cosyvoice2|P1\endcsname{0}
\expandafter\def\csname cvd@ext1.ext1|neg_accept_calibrated|audioseal_base|presence|cosyvoice2|P1\endcsname{300}
\expandafter\def\csname cv@ext1.ext1|neg_accept_calibrated|audioseal_base|presence|cosyvoice2|P1+A\endcsname{0.0067}
\expandafter\def\csname cvn@ext1.ext1|neg_accept_calibrated|audioseal_base|presence|cosyvoice2|P1+A\endcsname{2}
\expandafter\def\csname cvd@ext1.ext1|neg_accept_calibrated|audioseal_base|presence|cosyvoice2|P1+A\endcsname{300}
\expandafter\def\csname cv@ext1.ext1|neg_accept_calibrated|audioseal_base|presence|cosyvoice2|P2\endcsname{0}
\expandafter\def\csname cvn@ext1.ext1|neg_accept_calibrated|audioseal_base|presence|cosyvoice2|P2\endcsname{0}
\expandafter\def\csname cvd@ext1.ext1|neg_accept_calibrated|audioseal_base|presence|cosyvoice2|P2\endcsname{300}
\expandafter\def\csname cv@ext1.ext1|neg_accept_calibrated|audioseal_base|presence|cosyvoice2|P2+A\endcsname{0.0033}
\expandafter\def\csname cvn@ext1.ext1|neg_accept_calibrated|audioseal_base|presence|cosyvoice2|P2+A\endcsname{1}
\expandafter\def\csname cvd@ext1.ext1|neg_accept_calibrated|audioseal_base|presence|cosyvoice2|P2+A\endcsname{300}
\expandafter\def\csname cv@ext1.ext1|neg_accept_calibrated|audioseal_base|presence|cosyvoice2|P3\endcsname{0.0033}
\expandafter\def\csname cvn@ext1.ext1|neg_accept_calibrated|audioseal_base|presence|cosyvoice2|P3\endcsname{1}
\expandafter\def\csname cvd@ext1.ext1|neg_accept_calibrated|audioseal_base|presence|cosyvoice2|P3\endcsname{300}
\expandafter\def\csname cv@ext1.ext1|neg_accept_calibrated|audioseal_base|presence|cosyvoice2|P3+A\endcsname{0}
\expandafter\def\csname cvn@ext1.ext1|neg_accept_calibrated|audioseal_base|presence|cosyvoice2|P3+A\endcsname{0}
\expandafter\def\csname cvd@ext1.ext1|neg_accept_calibrated|audioseal_base|presence|cosyvoice2|P3+A\endcsname{300}
\expandafter\def\csname cv@ext1.ext1|neg_accept_calibrated|audioseal_base|presence|cosyvoice2|P4a\endcsname{0.0033}
\expandafter\def\csname cvn@ext1.ext1|neg_accept_calibrated|audioseal_base|presence|cosyvoice2|P4a\endcsname{1}
\expandafter\def\csname cvd@ext1.ext1|neg_accept_calibrated|audioseal_base|presence|cosyvoice2|P4a\endcsname{300}
\expandafter\def\csname cv@ext1.ext1|neg_accept_calibrated|audioseal_base|presence|cosyvoice2|P4a+A\endcsname{0.0033}
\expandafter\def\csname cvn@ext1.ext1|neg_accept_calibrated|audioseal_base|presence|cosyvoice2|P4a+A\endcsname{1}
\expandafter\def\csname cvd@ext1.ext1|neg_accept_calibrated|audioseal_base|presence|cosyvoice2|P4a+A\endcsname{300}
\expandafter\def\csname cv@ext1.ext1|neg_accept_calibrated|audioseal_base|presence|f5tts|C0\endcsname{0}
\expandafter\def\csname cvn@ext1.ext1|neg_accept_calibrated|audioseal_base|presence|f5tts|C0\endcsname{0}
\expandafter\def\csname cvd@ext1.ext1|neg_accept_calibrated|audioseal_base|presence|f5tts|C0\endcsname{298}
\expandafter\def\csname cv@ext1.ext1|neg_accept_calibrated|audioseal_base|presence|f5tts|P1\endcsname{0}
\expandafter\def\csname cvn@ext1.ext1|neg_accept_calibrated|audioseal_base|presence|f5tts|P1\endcsname{0}
\expandafter\def\csname cvd@ext1.ext1|neg_accept_calibrated|audioseal_base|presence|f5tts|P1\endcsname{298}
\expandafter\def\csname cv@ext1.ext1|neg_accept_calibrated|audioseal_base|presence|f5tts|P1+A\endcsname{0}
\expandafter\def\csname cvn@ext1.ext1|neg_accept_calibrated|audioseal_base|presence|f5tts|P1+A\endcsname{0}
\expandafter\def\csname cvd@ext1.ext1|neg_accept_calibrated|audioseal_base|presence|f5tts|P1+A\endcsname{298}
\expandafter\def\csname cv@ext1.ext1|neg_accept_calibrated|audioseal_base|presence|f5tts|P2\endcsname{0}
\expandafter\def\csname cvn@ext1.ext1|neg_accept_calibrated|audioseal_base|presence|f5tts|P2\endcsname{0}
\expandafter\def\csname cvd@ext1.ext1|neg_accept_calibrated|audioseal_base|presence|f5tts|P2\endcsname{298}
\expandafter\def\csname cv@ext1.ext1|neg_accept_calibrated|audioseal_base|presence|f5tts|P2+A\endcsname{0}
\expandafter\def\csname cvn@ext1.ext1|neg_accept_calibrated|audioseal_base|presence|f5tts|P2+A\endcsname{0}
\expandafter\def\csname cvd@ext1.ext1|neg_accept_calibrated|audioseal_base|presence|f5tts|P2+A\endcsname{298}
\expandafter\def\csname cv@ext1.ext1|neg_accept_calibrated|audioseal_base|presence|f5tts|P3\endcsname{0}
\expandafter\def\csname cvn@ext1.ext1|neg_accept_calibrated|audioseal_base|presence|f5tts|P3\endcsname{0}
\expandafter\def\csname cvd@ext1.ext1|neg_accept_calibrated|audioseal_base|presence|f5tts|P3\endcsname{298}
\expandafter\def\csname cv@ext1.ext1|neg_accept_calibrated|audioseal_base|presence|f5tts|P3+A\endcsname{0}
\expandafter\def\csname cvn@ext1.ext1|neg_accept_calibrated|audioseal_base|presence|f5tts|P3+A\endcsname{0}
\expandafter\def\csname cvd@ext1.ext1|neg_accept_calibrated|audioseal_base|presence|f5tts|P3+A\endcsname{298}
\expandafter\def\csname cv@ext1.ext1|neg_accept_calibrated|audioseal_base|presence|f5tts|P4a\endcsname{0}
\expandafter\def\csname cvn@ext1.ext1|neg_accept_calibrated|audioseal_base|presence|f5tts|P4a\endcsname{0}
\expandafter\def\csname cvd@ext1.ext1|neg_accept_calibrated|audioseal_base|presence|f5tts|P4a\endcsname{298}
\expandafter\def\csname cv@ext1.ext1|neg_accept_calibrated|audioseal_base|presence|f5tts|P4a+A\endcsname{0}
\expandafter\def\csname cvn@ext1.ext1|neg_accept_calibrated|audioseal_base|presence|f5tts|P4a+A\endcsname{0}
\expandafter\def\csname cvd@ext1.ext1|neg_accept_calibrated|audioseal_base|presence|f5tts|P4a+A\endcsname{298}
\expandafter\def\csname cv@ext1.ext1|neg_accept_calibrated|audioseal_streaming|payload16|chatterbox|C0\endcsname{0}
\expandafter\def\csname cvn@ext1.ext1|neg_accept_calibrated|audioseal_streaming|payload16|chatterbox|C0\endcsname{0}
\expandafter\def\csname cvd@ext1.ext1|neg_accept_calibrated|audioseal_streaming|payload16|chatterbox|C0\endcsname{300}
\expandafter\def\csname cv@ext1.ext1|neg_accept_calibrated|audioseal_streaming|payload16|chatterbox|P1\endcsname{0}
\expandafter\def\csname cvn@ext1.ext1|neg_accept_calibrated|audioseal_streaming|payload16|chatterbox|P1\endcsname{0}
\expandafter\def\csname cvd@ext1.ext1|neg_accept_calibrated|audioseal_streaming|payload16|chatterbox|P1\endcsname{300}
\expandafter\def\csname cv@ext1.ext1|neg_accept_calibrated|audioseal_streaming|payload16|chatterbox|P1+A\endcsname{0}
\expandafter\def\csname cvn@ext1.ext1|neg_accept_calibrated|audioseal_streaming|payload16|chatterbox|P1+A\endcsname{0}
\expandafter\def\csname cvd@ext1.ext1|neg_accept_calibrated|audioseal_streaming|payload16|chatterbox|P1+A\endcsname{300}
\expandafter\def\csname cv@ext1.ext1|neg_accept_calibrated|audioseal_streaming|payload16|chatterbox|P2\endcsname{0}
\expandafter\def\csname cvn@ext1.ext1|neg_accept_calibrated|audioseal_streaming|payload16|chatterbox|P2\endcsname{0}
\expandafter\def\csname cvd@ext1.ext1|neg_accept_calibrated|audioseal_streaming|payload16|chatterbox|P2\endcsname{300}
\expandafter\def\csname cv@ext1.ext1|neg_accept_calibrated|audioseal_streaming|payload16|chatterbox|P2+A\endcsname{0}
\expandafter\def\csname cvn@ext1.ext1|neg_accept_calibrated|audioseal_streaming|payload16|chatterbox|P2+A\endcsname{0}
\expandafter\def\csname cvd@ext1.ext1|neg_accept_calibrated|audioseal_streaming|payload16|chatterbox|P2+A\endcsname{300}
\expandafter\def\csname cv@ext1.ext1|neg_accept_calibrated|audioseal_streaming|payload16|chatterbox|P3\endcsname{0}
\expandafter\def\csname cvn@ext1.ext1|neg_accept_calibrated|audioseal_streaming|payload16|chatterbox|P3\endcsname{0}
\expandafter\def\csname cvd@ext1.ext1|neg_accept_calibrated|audioseal_streaming|payload16|chatterbox|P3\endcsname{300}
\expandafter\def\csname cv@ext1.ext1|neg_accept_calibrated|audioseal_streaming|payload16|chatterbox|P3+A\endcsname{0}
\expandafter\def\csname cvn@ext1.ext1|neg_accept_calibrated|audioseal_streaming|payload16|chatterbox|P3+A\endcsname{0}
\expandafter\def\csname cvd@ext1.ext1|neg_accept_calibrated|audioseal_streaming|payload16|chatterbox|P3+A\endcsname{300}
\expandafter\def\csname cv@ext1.ext1|neg_accept_calibrated|audioseal_streaming|payload16|chatterbox|P4a\endcsname{0}
\expandafter\def\csname cvn@ext1.ext1|neg_accept_calibrated|audioseal_streaming|payload16|chatterbox|P4a\endcsname{0}
\expandafter\def\csname cvd@ext1.ext1|neg_accept_calibrated|audioseal_streaming|payload16|chatterbox|P4a\endcsname{300}
\expandafter\def\csname cv@ext1.ext1|neg_accept_calibrated|audioseal_streaming|payload16|chatterbox|P4a+A\endcsname{0}
\expandafter\def\csname cvn@ext1.ext1|neg_accept_calibrated|audioseal_streaming|payload16|chatterbox|P4a+A\endcsname{0}
\expandafter\def\csname cvd@ext1.ext1|neg_accept_calibrated|audioseal_streaming|payload16|chatterbox|P4a+A\endcsname{300}
\expandafter\def\csname cv@ext1.ext1|neg_accept_calibrated|audioseal_streaming|payload16|cosyvoice2|C0\endcsname{0}
\expandafter\def\csname cvn@ext1.ext1|neg_accept_calibrated|audioseal_streaming|payload16|cosyvoice2|C0\endcsname{0}
\expandafter\def\csname cvd@ext1.ext1|neg_accept_calibrated|audioseal_streaming|payload16|cosyvoice2|C0\endcsname{300}
\expandafter\def\csname cv@ext1.ext1|neg_accept_calibrated|audioseal_streaming|payload16|cosyvoice2|P1\endcsname{0}
\expandafter\def\csname cvn@ext1.ext1|neg_accept_calibrated|audioseal_streaming|payload16|cosyvoice2|P1\endcsname{0}
\expandafter\def\csname cvd@ext1.ext1|neg_accept_calibrated|audioseal_streaming|payload16|cosyvoice2|P1\endcsname{300}
\expandafter\def\csname cv@ext1.ext1|neg_accept_calibrated|audioseal_streaming|payload16|cosyvoice2|P1+A\endcsname{0}
\expandafter\def\csname cvn@ext1.ext1|neg_accept_calibrated|audioseal_streaming|payload16|cosyvoice2|P1+A\endcsname{0}
\expandafter\def\csname cvd@ext1.ext1|neg_accept_calibrated|audioseal_streaming|payload16|cosyvoice2|P1+A\endcsname{300}
\expandafter\def\csname cv@ext1.ext1|neg_accept_calibrated|audioseal_streaming|payload16|cosyvoice2|P2\endcsname{0}
\expandafter\def\csname cvn@ext1.ext1|neg_accept_calibrated|audioseal_streaming|payload16|cosyvoice2|P2\endcsname{0}
\expandafter\def\csname cvd@ext1.ext1|neg_accept_calibrated|audioseal_streaming|payload16|cosyvoice2|P2\endcsname{300}
\expandafter\def\csname cv@ext1.ext1|neg_accept_calibrated|audioseal_streaming|payload16|cosyvoice2|P2+A\endcsname{0}
\expandafter\def\csname cvn@ext1.ext1|neg_accept_calibrated|audioseal_streaming|payload16|cosyvoice2|P2+A\endcsname{0}
\expandafter\def\csname cvd@ext1.ext1|neg_accept_calibrated|audioseal_streaming|payload16|cosyvoice2|P2+A\endcsname{300}
\expandafter\def\csname cv@ext1.ext1|neg_accept_calibrated|audioseal_streaming|payload16|cosyvoice2|P3\endcsname{0}
\expandafter\def\csname cvn@ext1.ext1|neg_accept_calibrated|audioseal_streaming|payload16|cosyvoice2|P3\endcsname{0}
\expandafter\def\csname cvd@ext1.ext1|neg_accept_calibrated|audioseal_streaming|payload16|cosyvoice2|P3\endcsname{300}
\expandafter\def\csname cv@ext1.ext1|neg_accept_calibrated|audioseal_streaming|payload16|cosyvoice2|P3+A\endcsname{0}
\expandafter\def\csname cvn@ext1.ext1|neg_accept_calibrated|audioseal_streaming|payload16|cosyvoice2|P3+A\endcsname{0}
\expandafter\def\csname cvd@ext1.ext1|neg_accept_calibrated|audioseal_streaming|payload16|cosyvoice2|P3+A\endcsname{300}
\expandafter\def\csname cv@ext1.ext1|neg_accept_calibrated|audioseal_streaming|payload16|cosyvoice2|P4a\endcsname{0}
\expandafter\def\csname cvn@ext1.ext1|neg_accept_calibrated|audioseal_streaming|payload16|cosyvoice2|P4a\endcsname{0}
\expandafter\def\csname cvd@ext1.ext1|neg_accept_calibrated|audioseal_streaming|payload16|cosyvoice2|P4a\endcsname{300}
\expandafter\def\csname cv@ext1.ext1|neg_accept_calibrated|audioseal_streaming|payload16|cosyvoice2|P4a+A\endcsname{0}
\expandafter\def\csname cvn@ext1.ext1|neg_accept_calibrated|audioseal_streaming|payload16|cosyvoice2|P4a+A\endcsname{0}
\expandafter\def\csname cvd@ext1.ext1|neg_accept_calibrated|audioseal_streaming|payload16|cosyvoice2|P4a+A\endcsname{300}
\expandafter\def\csname cv@ext1.ext1|neg_accept_calibrated|audioseal_streaming|payload16|f5tts|C0\endcsname{0}
\expandafter\def\csname cvn@ext1.ext1|neg_accept_calibrated|audioseal_streaming|payload16|f5tts|C0\endcsname{0}
\expandafter\def\csname cvd@ext1.ext1|neg_accept_calibrated|audioseal_streaming|payload16|f5tts|C0\endcsname{298}
\expandafter\def\csname cv@ext1.ext1|neg_accept_calibrated|audioseal_streaming|payload16|f5tts|P1\endcsname{0}
\expandafter\def\csname cvn@ext1.ext1|neg_accept_calibrated|audioseal_streaming|payload16|f5tts|P1\endcsname{0}
\expandafter\def\csname cvd@ext1.ext1|neg_accept_calibrated|audioseal_streaming|payload16|f5tts|P1\endcsname{298}
\expandafter\def\csname cv@ext1.ext1|neg_accept_calibrated|audioseal_streaming|payload16|f5tts|P1+A\endcsname{0}
\expandafter\def\csname cvn@ext1.ext1|neg_accept_calibrated|audioseal_streaming|payload16|f5tts|P1+A\endcsname{0}
\expandafter\def\csname cvd@ext1.ext1|neg_accept_calibrated|audioseal_streaming|payload16|f5tts|P1+A\endcsname{298}
\expandafter\def\csname cv@ext1.ext1|neg_accept_calibrated|audioseal_streaming|payload16|f5tts|P2\endcsname{0}
\expandafter\def\csname cvn@ext1.ext1|neg_accept_calibrated|audioseal_streaming|payload16|f5tts|P2\endcsname{0}
\expandafter\def\csname cvd@ext1.ext1|neg_accept_calibrated|audioseal_streaming|payload16|f5tts|P2\endcsname{298}
\expandafter\def\csname cv@ext1.ext1|neg_accept_calibrated|audioseal_streaming|payload16|f5tts|P2+A\endcsname{0}
\expandafter\def\csname cvn@ext1.ext1|neg_accept_calibrated|audioseal_streaming|payload16|f5tts|P2+A\endcsname{0}
\expandafter\def\csname cvd@ext1.ext1|neg_accept_calibrated|audioseal_streaming|payload16|f5tts|P2+A\endcsname{298}
\expandafter\def\csname cv@ext1.ext1|neg_accept_calibrated|audioseal_streaming|payload16|f5tts|P3\endcsname{0}
\expandafter\def\csname cvn@ext1.ext1|neg_accept_calibrated|audioseal_streaming|payload16|f5tts|P3\endcsname{0}
\expandafter\def\csname cvd@ext1.ext1|neg_accept_calibrated|audioseal_streaming|payload16|f5tts|P3\endcsname{298}
\expandafter\def\csname cv@ext1.ext1|neg_accept_calibrated|audioseal_streaming|payload16|f5tts|P3+A\endcsname{0}
\expandafter\def\csname cvn@ext1.ext1|neg_accept_calibrated|audioseal_streaming|payload16|f5tts|P3+A\endcsname{0}
\expandafter\def\csname cvd@ext1.ext1|neg_accept_calibrated|audioseal_streaming|payload16|f5tts|P3+A\endcsname{298}
\expandafter\def\csname cv@ext1.ext1|neg_accept_calibrated|audioseal_streaming|payload16|f5tts|P4a\endcsname{0}
\expandafter\def\csname cvn@ext1.ext1|neg_accept_calibrated|audioseal_streaming|payload16|f5tts|P4a\endcsname{0}
\expandafter\def\csname cvd@ext1.ext1|neg_accept_calibrated|audioseal_streaming|payload16|f5tts|P4a\endcsname{298}
\expandafter\def\csname cv@ext1.ext1|neg_accept_calibrated|audioseal_streaming|payload16|f5tts|P4a+A\endcsname{0}
\expandafter\def\csname cvn@ext1.ext1|neg_accept_calibrated|audioseal_streaming|payload16|f5tts|P4a+A\endcsname{0}
\expandafter\def\csname cvd@ext1.ext1|neg_accept_calibrated|audioseal_streaming|payload16|f5tts|P4a+A\endcsname{298}
\expandafter\def\csname cv@ext1.ext1|neg_accept_calibrated|audioseal_streaming|presence|chatterbox|C0\endcsname{0}
\expandafter\def\csname cvn@ext1.ext1|neg_accept_calibrated|audioseal_streaming|presence|chatterbox|C0\endcsname{0}
\expandafter\def\csname cvd@ext1.ext1|neg_accept_calibrated|audioseal_streaming|presence|chatterbox|C0\endcsname{300}
\expandafter\def\csname cv@ext1.ext1|neg_accept_calibrated|audioseal_streaming|presence|chatterbox|P1\endcsname{0}
\expandafter\def\csname cvn@ext1.ext1|neg_accept_calibrated|audioseal_streaming|presence|chatterbox|P1\endcsname{0}
\expandafter\def\csname cvd@ext1.ext1|neg_accept_calibrated|audioseal_streaming|presence|chatterbox|P1\endcsname{300}
\expandafter\def\csname cv@ext1.ext1|neg_accept_calibrated|audioseal_streaming|presence|chatterbox|P1+A\endcsname{0}
\expandafter\def\csname cvn@ext1.ext1|neg_accept_calibrated|audioseal_streaming|presence|chatterbox|P1+A\endcsname{0}
\expandafter\def\csname cvd@ext1.ext1|neg_accept_calibrated|audioseal_streaming|presence|chatterbox|P1+A\endcsname{300}
\expandafter\def\csname cv@ext1.ext1|neg_accept_calibrated|audioseal_streaming|presence|chatterbox|P2\endcsname{0}
\expandafter\def\csname cvn@ext1.ext1|neg_accept_calibrated|audioseal_streaming|presence|chatterbox|P2\endcsname{0}
\expandafter\def\csname cvd@ext1.ext1|neg_accept_calibrated|audioseal_streaming|presence|chatterbox|P2\endcsname{300}
\expandafter\def\csname cv@ext1.ext1|neg_accept_calibrated|audioseal_streaming|presence|chatterbox|P2+A\endcsname{0}
\expandafter\def\csname cvn@ext1.ext1|neg_accept_calibrated|audioseal_streaming|presence|chatterbox|P2+A\endcsname{0}
\expandafter\def\csname cvd@ext1.ext1|neg_accept_calibrated|audioseal_streaming|presence|chatterbox|P2+A\endcsname{300}
\expandafter\def\csname cv@ext1.ext1|neg_accept_calibrated|audioseal_streaming|presence|chatterbox|P3\endcsname{0}
\expandafter\def\csname cvn@ext1.ext1|neg_accept_calibrated|audioseal_streaming|presence|chatterbox|P3\endcsname{0}
\expandafter\def\csname cvd@ext1.ext1|neg_accept_calibrated|audioseal_streaming|presence|chatterbox|P3\endcsname{300}
\expandafter\def\csname cv@ext1.ext1|neg_accept_calibrated|audioseal_streaming|presence|chatterbox|P3+A\endcsname{0}
\expandafter\def\csname cvn@ext1.ext1|neg_accept_calibrated|audioseal_streaming|presence|chatterbox|P3+A\endcsname{0}
\expandafter\def\csname cvd@ext1.ext1|neg_accept_calibrated|audioseal_streaming|presence|chatterbox|P3+A\endcsname{300}
\expandafter\def\csname cv@ext1.ext1|neg_accept_calibrated|audioseal_streaming|presence|chatterbox|P4a\endcsname{0}
\expandafter\def\csname cvn@ext1.ext1|neg_accept_calibrated|audioseal_streaming|presence|chatterbox|P4a\endcsname{0}
\expandafter\def\csname cvd@ext1.ext1|neg_accept_calibrated|audioseal_streaming|presence|chatterbox|P4a\endcsname{300}
\expandafter\def\csname cv@ext1.ext1|neg_accept_calibrated|audioseal_streaming|presence|chatterbox|P4a+A\endcsname{0}
\expandafter\def\csname cvn@ext1.ext1|neg_accept_calibrated|audioseal_streaming|presence|chatterbox|P4a+A\endcsname{0}
\expandafter\def\csname cvd@ext1.ext1|neg_accept_calibrated|audioseal_streaming|presence|chatterbox|P4a+A\endcsname{300}
\expandafter\def\csname cv@ext1.ext1|neg_accept_calibrated|audioseal_streaming|presence|cosyvoice2|C0\endcsname{0}
\expandafter\def\csname cvn@ext1.ext1|neg_accept_calibrated|audioseal_streaming|presence|cosyvoice2|C0\endcsname{0}
\expandafter\def\csname cvd@ext1.ext1|neg_accept_calibrated|audioseal_streaming|presence|cosyvoice2|C0\endcsname{300}
\expandafter\def\csname cv@ext1.ext1|neg_accept_calibrated|audioseal_streaming|presence|cosyvoice2|P1\endcsname{0}
\expandafter\def\csname cvn@ext1.ext1|neg_accept_calibrated|audioseal_streaming|presence|cosyvoice2|P1\endcsname{0}
\expandafter\def\csname cvd@ext1.ext1|neg_accept_calibrated|audioseal_streaming|presence|cosyvoice2|P1\endcsname{300}
\expandafter\def\csname cv@ext1.ext1|neg_accept_calibrated|audioseal_streaming|presence|cosyvoice2|P1+A\endcsname{0}
\expandafter\def\csname cvn@ext1.ext1|neg_accept_calibrated|audioseal_streaming|presence|cosyvoice2|P1+A\endcsname{0}
\expandafter\def\csname cvd@ext1.ext1|neg_accept_calibrated|audioseal_streaming|presence|cosyvoice2|P1+A\endcsname{300}
\expandafter\def\csname cv@ext1.ext1|neg_accept_calibrated|audioseal_streaming|presence|cosyvoice2|P2\endcsname{0}
\expandafter\def\csname cvn@ext1.ext1|neg_accept_calibrated|audioseal_streaming|presence|cosyvoice2|P2\endcsname{0}
\expandafter\def\csname cvd@ext1.ext1|neg_accept_calibrated|audioseal_streaming|presence|cosyvoice2|P2\endcsname{300}
\expandafter\def\csname cv@ext1.ext1|neg_accept_calibrated|audioseal_streaming|presence|cosyvoice2|P2+A\endcsname{0}
\expandafter\def\csname cvn@ext1.ext1|neg_accept_calibrated|audioseal_streaming|presence|cosyvoice2|P2+A\endcsname{0}
\expandafter\def\csname cvd@ext1.ext1|neg_accept_calibrated|audioseal_streaming|presence|cosyvoice2|P2+A\endcsname{300}
\expandafter\def\csname cv@ext1.ext1|neg_accept_calibrated|audioseal_streaming|presence|cosyvoice2|P3\endcsname{0}
\expandafter\def\csname cvn@ext1.ext1|neg_accept_calibrated|audioseal_streaming|presence|cosyvoice2|P3\endcsname{0}
\expandafter\def\csname cvd@ext1.ext1|neg_accept_calibrated|audioseal_streaming|presence|cosyvoice2|P3\endcsname{300}
\expandafter\def\csname cv@ext1.ext1|neg_accept_calibrated|audioseal_streaming|presence|cosyvoice2|P3+A\endcsname{0}
\expandafter\def\csname cvn@ext1.ext1|neg_accept_calibrated|audioseal_streaming|presence|cosyvoice2|P3+A\endcsname{0}
\expandafter\def\csname cvd@ext1.ext1|neg_accept_calibrated|audioseal_streaming|presence|cosyvoice2|P3+A\endcsname{300}
\expandafter\def\csname cv@ext1.ext1|neg_accept_calibrated|audioseal_streaming|presence|cosyvoice2|P4a\endcsname{0}
\expandafter\def\csname cvn@ext1.ext1|neg_accept_calibrated|audioseal_streaming|presence|cosyvoice2|P4a\endcsname{0}
\expandafter\def\csname cvd@ext1.ext1|neg_accept_calibrated|audioseal_streaming|presence|cosyvoice2|P4a\endcsname{300}
\expandafter\def\csname cv@ext1.ext1|neg_accept_calibrated|audioseal_streaming|presence|cosyvoice2|P4a+A\endcsname{0}
\expandafter\def\csname cvn@ext1.ext1|neg_accept_calibrated|audioseal_streaming|presence|cosyvoice2|P4a+A\endcsname{0}
\expandafter\def\csname cvd@ext1.ext1|neg_accept_calibrated|audioseal_streaming|presence|cosyvoice2|P4a+A\endcsname{300}
\expandafter\def\csname cv@ext1.ext1|neg_accept_calibrated|audioseal_streaming|presence|f5tts|C0\endcsname{0}
\expandafter\def\csname cvn@ext1.ext1|neg_accept_calibrated|audioseal_streaming|presence|f5tts|C0\endcsname{0}
\expandafter\def\csname cvd@ext1.ext1|neg_accept_calibrated|audioseal_streaming|presence|f5tts|C0\endcsname{298}
\expandafter\def\csname cv@ext1.ext1|neg_accept_calibrated|audioseal_streaming|presence|f5tts|P1\endcsname{0}
\expandafter\def\csname cvn@ext1.ext1|neg_accept_calibrated|audioseal_streaming|presence|f5tts|P1\endcsname{0}
\expandafter\def\csname cvd@ext1.ext1|neg_accept_calibrated|audioseal_streaming|presence|f5tts|P1\endcsname{298}
\expandafter\def\csname cv@ext1.ext1|neg_accept_calibrated|audioseal_streaming|presence|f5tts|P1+A\endcsname{0}
\expandafter\def\csname cvn@ext1.ext1|neg_accept_calibrated|audioseal_streaming|presence|f5tts|P1+A\endcsname{0}
\expandafter\def\csname cvd@ext1.ext1|neg_accept_calibrated|audioseal_streaming|presence|f5tts|P1+A\endcsname{298}
\expandafter\def\csname cv@ext1.ext1|neg_accept_calibrated|audioseal_streaming|presence|f5tts|P2\endcsname{0}
\expandafter\def\csname cvn@ext1.ext1|neg_accept_calibrated|audioseal_streaming|presence|f5tts|P2\endcsname{0}
\expandafter\def\csname cvd@ext1.ext1|neg_accept_calibrated|audioseal_streaming|presence|f5tts|P2\endcsname{298}
\expandafter\def\csname cv@ext1.ext1|neg_accept_calibrated|audioseal_streaming|presence|f5tts|P2+A\endcsname{0}
\expandafter\def\csname cvn@ext1.ext1|neg_accept_calibrated|audioseal_streaming|presence|f5tts|P2+A\endcsname{0}
\expandafter\def\csname cvd@ext1.ext1|neg_accept_calibrated|audioseal_streaming|presence|f5tts|P2+A\endcsname{298}
\expandafter\def\csname cv@ext1.ext1|neg_accept_calibrated|audioseal_streaming|presence|f5tts|P3\endcsname{0}
\expandafter\def\csname cvn@ext1.ext1|neg_accept_calibrated|audioseal_streaming|presence|f5tts|P3\endcsname{0}
\expandafter\def\csname cvd@ext1.ext1|neg_accept_calibrated|audioseal_streaming|presence|f5tts|P3\endcsname{298}
\expandafter\def\csname cv@ext1.ext1|neg_accept_calibrated|audioseal_streaming|presence|f5tts|P3+A\endcsname{0}
\expandafter\def\csname cvn@ext1.ext1|neg_accept_calibrated|audioseal_streaming|presence|f5tts|P3+A\endcsname{0}
\expandafter\def\csname cvd@ext1.ext1|neg_accept_calibrated|audioseal_streaming|presence|f5tts|P3+A\endcsname{298}
\expandafter\def\csname cv@ext1.ext1|neg_accept_calibrated|audioseal_streaming|presence|f5tts|P4a\endcsname{0.0034}
\expandafter\def\csname cvn@ext1.ext1|neg_accept_calibrated|audioseal_streaming|presence|f5tts|P4a\endcsname{1}
\expandafter\def\csname cvd@ext1.ext1|neg_accept_calibrated|audioseal_streaming|presence|f5tts|P4a\endcsname{298}
\expandafter\def\csname cv@ext1.ext1|neg_accept_calibrated|audioseal_streaming|presence|f5tts|P4a+A\endcsname{0}
\expandafter\def\csname cvn@ext1.ext1|neg_accept_calibrated|audioseal_streaming|presence|f5tts|P4a+A\endcsname{0}
\expandafter\def\csname cvd@ext1.ext1|neg_accept_calibrated|audioseal_streaming|presence|f5tts|P4a+A\endcsname{298}
\expandafter\def\csname cv@ext1.ext1|neg_accept_calibrated|aware|payload20|chatterbox|C0\endcsname{0}
\expandafter\def\csname cvn@ext1.ext1|neg_accept_calibrated|aware|payload20|chatterbox|C0\endcsname{0}
\expandafter\def\csname cvd@ext1.ext1|neg_accept_calibrated|aware|payload20|chatterbox|C0\endcsname{300}
\expandafter\def\csname cv@ext1.ext1|neg_accept_calibrated|aware|payload20|chatterbox|P1\endcsname{0}
\expandafter\def\csname cvn@ext1.ext1|neg_accept_calibrated|aware|payload20|chatterbox|P1\endcsname{0}
\expandafter\def\csname cvd@ext1.ext1|neg_accept_calibrated|aware|payload20|chatterbox|P1\endcsname{300}
\expandafter\def\csname cv@ext1.ext1|neg_accept_calibrated|aware|payload20|chatterbox|P1+A\endcsname{0}
\expandafter\def\csname cvn@ext1.ext1|neg_accept_calibrated|aware|payload20|chatterbox|P1+A\endcsname{0}
\expandafter\def\csname cvd@ext1.ext1|neg_accept_calibrated|aware|payload20|chatterbox|P1+A\endcsname{300}
\expandafter\def\csname cv@ext1.ext1|neg_accept_calibrated|aware|payload20|chatterbox|P2\endcsname{0}
\expandafter\def\csname cvn@ext1.ext1|neg_accept_calibrated|aware|payload20|chatterbox|P2\endcsname{0}
\expandafter\def\csname cvd@ext1.ext1|neg_accept_calibrated|aware|payload20|chatterbox|P2\endcsname{300}
\expandafter\def\csname cv@ext1.ext1|neg_accept_calibrated|aware|payload20|chatterbox|P2+A\endcsname{0}
\expandafter\def\csname cvn@ext1.ext1|neg_accept_calibrated|aware|payload20|chatterbox|P2+A\endcsname{0}
\expandafter\def\csname cvd@ext1.ext1|neg_accept_calibrated|aware|payload20|chatterbox|P2+A\endcsname{300}
\expandafter\def\csname cv@ext1.ext1|neg_accept_calibrated|aware|payload20|chatterbox|P3\endcsname{0}
\expandafter\def\csname cvn@ext1.ext1|neg_accept_calibrated|aware|payload20|chatterbox|P3\endcsname{0}
\expandafter\def\csname cvd@ext1.ext1|neg_accept_calibrated|aware|payload20|chatterbox|P3\endcsname{300}
\expandafter\def\csname cv@ext1.ext1|neg_accept_calibrated|aware|payload20|chatterbox|P3+A\endcsname{0.0033}
\expandafter\def\csname cvn@ext1.ext1|neg_accept_calibrated|aware|payload20|chatterbox|P3+A\endcsname{1}
\expandafter\def\csname cvd@ext1.ext1|neg_accept_calibrated|aware|payload20|chatterbox|P3+A\endcsname{300}
\expandafter\def\csname cv@ext1.ext1|neg_accept_calibrated|aware|payload20|chatterbox|P4a\endcsname{0}
\expandafter\def\csname cvn@ext1.ext1|neg_accept_calibrated|aware|payload20|chatterbox|P4a\endcsname{0}
\expandafter\def\csname cvd@ext1.ext1|neg_accept_calibrated|aware|payload20|chatterbox|P4a\endcsname{300}
\expandafter\def\csname cv@ext1.ext1|neg_accept_calibrated|aware|payload20|chatterbox|P4a+A\endcsname{0.0033}
\expandafter\def\csname cvn@ext1.ext1|neg_accept_calibrated|aware|payload20|chatterbox|P4a+A\endcsname{1}
\expandafter\def\csname cvd@ext1.ext1|neg_accept_calibrated|aware|payload20|chatterbox|P4a+A\endcsname{300}
\expandafter\def\csname cv@ext1.ext1|neg_accept_calibrated|aware|payload20|cosyvoice2|C0\endcsname{0}
\expandafter\def\csname cvn@ext1.ext1|neg_accept_calibrated|aware|payload20|cosyvoice2|C0\endcsname{0}
\expandafter\def\csname cvd@ext1.ext1|neg_accept_calibrated|aware|payload20|cosyvoice2|C0\endcsname{300}
\expandafter\def\csname cv@ext1.ext1|neg_accept_calibrated|aware|payload20|cosyvoice2|P1\endcsname{0}
\expandafter\def\csname cvn@ext1.ext1|neg_accept_calibrated|aware|payload20|cosyvoice2|P1\endcsname{0}
\expandafter\def\csname cvd@ext1.ext1|neg_accept_calibrated|aware|payload20|cosyvoice2|P1\endcsname{300}
\expandafter\def\csname cv@ext1.ext1|neg_accept_calibrated|aware|payload20|cosyvoice2|P1+A\endcsname{0}
\expandafter\def\csname cvn@ext1.ext1|neg_accept_calibrated|aware|payload20|cosyvoice2|P1+A\endcsname{0}
\expandafter\def\csname cvd@ext1.ext1|neg_accept_calibrated|aware|payload20|cosyvoice2|P1+A\endcsname{300}
\expandafter\def\csname cv@ext1.ext1|neg_accept_calibrated|aware|payload20|cosyvoice2|P2\endcsname{0}
\expandafter\def\csname cvn@ext1.ext1|neg_accept_calibrated|aware|payload20|cosyvoice2|P2\endcsname{0}
\expandafter\def\csname cvd@ext1.ext1|neg_accept_calibrated|aware|payload20|cosyvoice2|P2\endcsname{300}
\expandafter\def\csname cv@ext1.ext1|neg_accept_calibrated|aware|payload20|cosyvoice2|P2+A\endcsname{0}
\expandafter\def\csname cvn@ext1.ext1|neg_accept_calibrated|aware|payload20|cosyvoice2|P2+A\endcsname{0}
\expandafter\def\csname cvd@ext1.ext1|neg_accept_calibrated|aware|payload20|cosyvoice2|P2+A\endcsname{300}
\expandafter\def\csname cv@ext1.ext1|neg_accept_calibrated|aware|payload20|cosyvoice2|P3\endcsname{0.0033}
\expandafter\def\csname cvn@ext1.ext1|neg_accept_calibrated|aware|payload20|cosyvoice2|P3\endcsname{1}
\expandafter\def\csname cvd@ext1.ext1|neg_accept_calibrated|aware|payload20|cosyvoice2|P3\endcsname{300}
\expandafter\def\csname cv@ext1.ext1|neg_accept_calibrated|aware|payload20|cosyvoice2|P3+A\endcsname{0.0033}
\expandafter\def\csname cvn@ext1.ext1|neg_accept_calibrated|aware|payload20|cosyvoice2|P3+A\endcsname{1}
\expandafter\def\csname cvd@ext1.ext1|neg_accept_calibrated|aware|payload20|cosyvoice2|P3+A\endcsname{300}
\expandafter\def\csname cv@ext1.ext1|neg_accept_calibrated|aware|payload20|cosyvoice2|P4a\endcsname{0.0033}
\expandafter\def\csname cvn@ext1.ext1|neg_accept_calibrated|aware|payload20|cosyvoice2|P4a\endcsname{1}
\expandafter\def\csname cvd@ext1.ext1|neg_accept_calibrated|aware|payload20|cosyvoice2|P4a\endcsname{300}
\expandafter\def\csname cv@ext1.ext1|neg_accept_calibrated|aware|payload20|cosyvoice2|P4a+A\endcsname{0}
\expandafter\def\csname cvn@ext1.ext1|neg_accept_calibrated|aware|payload20|cosyvoice2|P4a+A\endcsname{0}
\expandafter\def\csname cvd@ext1.ext1|neg_accept_calibrated|aware|payload20|cosyvoice2|P4a+A\endcsname{300}
\expandafter\def\csname cv@ext1.ext1|neg_accept_calibrated|aware|payload20|f5tts|C0\endcsname{0}
\expandafter\def\csname cvn@ext1.ext1|neg_accept_calibrated|aware|payload20|f5tts|C0\endcsname{0}
\expandafter\def\csname cvd@ext1.ext1|neg_accept_calibrated|aware|payload20|f5tts|C0\endcsname{298}
\expandafter\def\csname cv@ext1.ext1|neg_accept_calibrated|aware|payload20|f5tts|P1\endcsname{0}
\expandafter\def\csname cvn@ext1.ext1|neg_accept_calibrated|aware|payload20|f5tts|P1\endcsname{0}
\expandafter\def\csname cvd@ext1.ext1|neg_accept_calibrated|aware|payload20|f5tts|P1\endcsname{298}
\expandafter\def\csname cv@ext1.ext1|neg_accept_calibrated|aware|payload20|f5tts|P1+A\endcsname{0}
\expandafter\def\csname cvn@ext1.ext1|neg_accept_calibrated|aware|payload20|f5tts|P1+A\endcsname{0}
\expandafter\def\csname cvd@ext1.ext1|neg_accept_calibrated|aware|payload20|f5tts|P1+A\endcsname{298}
\expandafter\def\csname cv@ext1.ext1|neg_accept_calibrated|aware|payload20|f5tts|P2\endcsname{0}
\expandafter\def\csname cvn@ext1.ext1|neg_accept_calibrated|aware|payload20|f5tts|P2\endcsname{0}
\expandafter\def\csname cvd@ext1.ext1|neg_accept_calibrated|aware|payload20|f5tts|P2\endcsname{298}
\expandafter\def\csname cv@ext1.ext1|neg_accept_calibrated|aware|payload20|f5tts|P2+A\endcsname{0}
\expandafter\def\csname cvn@ext1.ext1|neg_accept_calibrated|aware|payload20|f5tts|P2+A\endcsname{0}
\expandafter\def\csname cvd@ext1.ext1|neg_accept_calibrated|aware|payload20|f5tts|P2+A\endcsname{298}
\expandafter\def\csname cv@ext1.ext1|neg_accept_calibrated|aware|payload20|f5tts|P3\endcsname{0}
\expandafter\def\csname cvn@ext1.ext1|neg_accept_calibrated|aware|payload20|f5tts|P3\endcsname{0}
\expandafter\def\csname cvd@ext1.ext1|neg_accept_calibrated|aware|payload20|f5tts|P3\endcsname{298}
\expandafter\def\csname cv@ext1.ext1|neg_accept_calibrated|aware|payload20|f5tts|P3+A\endcsname{0}
\expandafter\def\csname cvn@ext1.ext1|neg_accept_calibrated|aware|payload20|f5tts|P3+A\endcsname{0}
\expandafter\def\csname cvd@ext1.ext1|neg_accept_calibrated|aware|payload20|f5tts|P3+A\endcsname{298}
\expandafter\def\csname cv@ext1.ext1|neg_accept_calibrated|aware|payload20|f5tts|P4a\endcsname{0}
\expandafter\def\csname cvn@ext1.ext1|neg_accept_calibrated|aware|payload20|f5tts|P4a\endcsname{0}
\expandafter\def\csname cvd@ext1.ext1|neg_accept_calibrated|aware|payload20|f5tts|P4a\endcsname{298}
\expandafter\def\csname cv@ext1.ext1|neg_accept_calibrated|aware|payload20|f5tts|P4a+A\endcsname{0}
\expandafter\def\csname cvn@ext1.ext1|neg_accept_calibrated|aware|payload20|f5tts|P4a+A\endcsname{0}
\expandafter\def\csname cvd@ext1.ext1|neg_accept_calibrated|aware|payload20|f5tts|P4a+A\endcsname{298}
\expandafter\def\csname cv@ext1.ext1|neg_accept_calibrated|aware|presence|chatterbox|C0\endcsname{0}
\expandafter\def\csname cvn@ext1.ext1|neg_accept_calibrated|aware|presence|chatterbox|C0\endcsname{0}
\expandafter\def\csname cvd@ext1.ext1|neg_accept_calibrated|aware|presence|chatterbox|C0\endcsname{300}
\expandafter\def\csname cv@ext1.ext1|neg_accept_calibrated|aware|presence|chatterbox|P1\endcsname{0}
\expandafter\def\csname cvn@ext1.ext1|neg_accept_calibrated|aware|presence|chatterbox|P1\endcsname{0}
\expandafter\def\csname cvd@ext1.ext1|neg_accept_calibrated|aware|presence|chatterbox|P1\endcsname{300}
\expandafter\def\csname cv@ext1.ext1|neg_accept_calibrated|aware|presence|chatterbox|P1+A\endcsname{0}
\expandafter\def\csname cvn@ext1.ext1|neg_accept_calibrated|aware|presence|chatterbox|P1+A\endcsname{0}
\expandafter\def\csname cvd@ext1.ext1|neg_accept_calibrated|aware|presence|chatterbox|P1+A\endcsname{300}
\expandafter\def\csname cv@ext1.ext1|neg_accept_calibrated|aware|presence|chatterbox|P2\endcsname{0}
\expandafter\def\csname cvn@ext1.ext1|neg_accept_calibrated|aware|presence|chatterbox|P2\endcsname{0}
\expandafter\def\csname cvd@ext1.ext1|neg_accept_calibrated|aware|presence|chatterbox|P2\endcsname{300}
\expandafter\def\csname cv@ext1.ext1|neg_accept_calibrated|aware|presence|chatterbox|P2+A\endcsname{0}
\expandafter\def\csname cvn@ext1.ext1|neg_accept_calibrated|aware|presence|chatterbox|P2+A\endcsname{0}
\expandafter\def\csname cvd@ext1.ext1|neg_accept_calibrated|aware|presence|chatterbox|P2+A\endcsname{300}
\expandafter\def\csname cv@ext1.ext1|neg_accept_calibrated|aware|presence|chatterbox|P3\endcsname{0}
\expandafter\def\csname cvn@ext1.ext1|neg_accept_calibrated|aware|presence|chatterbox|P3\endcsname{0}
\expandafter\def\csname cvd@ext1.ext1|neg_accept_calibrated|aware|presence|chatterbox|P3\endcsname{300}
\expandafter\def\csname cv@ext1.ext1|neg_accept_calibrated|aware|presence|chatterbox|P3+A\endcsname{0}
\expandafter\def\csname cvn@ext1.ext1|neg_accept_calibrated|aware|presence|chatterbox|P3+A\endcsname{0}
\expandafter\def\csname cvd@ext1.ext1|neg_accept_calibrated|aware|presence|chatterbox|P3+A\endcsname{300}
\expandafter\def\csname cv@ext1.ext1|neg_accept_calibrated|aware|presence|chatterbox|P4a\endcsname{0}
\expandafter\def\csname cvn@ext1.ext1|neg_accept_calibrated|aware|presence|chatterbox|P4a\endcsname{0}
\expandafter\def\csname cvd@ext1.ext1|neg_accept_calibrated|aware|presence|chatterbox|P4a\endcsname{300}
\expandafter\def\csname cv@ext1.ext1|neg_accept_calibrated|aware|presence|chatterbox|P4a+A\endcsname{0}
\expandafter\def\csname cvn@ext1.ext1|neg_accept_calibrated|aware|presence|chatterbox|P4a+A\endcsname{0}
\expandafter\def\csname cvd@ext1.ext1|neg_accept_calibrated|aware|presence|chatterbox|P4a+A\endcsname{300}
\expandafter\def\csname cv@ext1.ext1|neg_accept_calibrated|aware|presence|cosyvoice2|C0\endcsname{0}
\expandafter\def\csname cvn@ext1.ext1|neg_accept_calibrated|aware|presence|cosyvoice2|C0\endcsname{0}
\expandafter\def\csname cvd@ext1.ext1|neg_accept_calibrated|aware|presence|cosyvoice2|C0\endcsname{300}
\expandafter\def\csname cv@ext1.ext1|neg_accept_calibrated|aware|presence|cosyvoice2|P1\endcsname{0.0033}
\expandafter\def\csname cvn@ext1.ext1|neg_accept_calibrated|aware|presence|cosyvoice2|P1\endcsname{1}
\expandafter\def\csname cvd@ext1.ext1|neg_accept_calibrated|aware|presence|cosyvoice2|P1\endcsname{300}
\expandafter\def\csname cv@ext1.ext1|neg_accept_calibrated|aware|presence|cosyvoice2|P1+A\endcsname{0}
\expandafter\def\csname cvn@ext1.ext1|neg_accept_calibrated|aware|presence|cosyvoice2|P1+A\endcsname{0}
\expandafter\def\csname cvd@ext1.ext1|neg_accept_calibrated|aware|presence|cosyvoice2|P1+A\endcsname{300}
\expandafter\def\csname cv@ext1.ext1|neg_accept_calibrated|aware|presence|cosyvoice2|P2\endcsname{0}
\expandafter\def\csname cvn@ext1.ext1|neg_accept_calibrated|aware|presence|cosyvoice2|P2\endcsname{0}
\expandafter\def\csname cvd@ext1.ext1|neg_accept_calibrated|aware|presence|cosyvoice2|P2\endcsname{300}
\expandafter\def\csname cv@ext1.ext1|neg_accept_calibrated|aware|presence|cosyvoice2|P2+A\endcsname{0}
\expandafter\def\csname cvn@ext1.ext1|neg_accept_calibrated|aware|presence|cosyvoice2|P2+A\endcsname{0}
\expandafter\def\csname cvd@ext1.ext1|neg_accept_calibrated|aware|presence|cosyvoice2|P2+A\endcsname{300}
\expandafter\def\csname cv@ext1.ext1|neg_accept_calibrated|aware|presence|cosyvoice2|P3\endcsname{0}
\expandafter\def\csname cvn@ext1.ext1|neg_accept_calibrated|aware|presence|cosyvoice2|P3\endcsname{0}
\expandafter\def\csname cvd@ext1.ext1|neg_accept_calibrated|aware|presence|cosyvoice2|P3\endcsname{300}
\expandafter\def\csname cv@ext1.ext1|neg_accept_calibrated|aware|presence|cosyvoice2|P3+A\endcsname{0}
\expandafter\def\csname cvn@ext1.ext1|neg_accept_calibrated|aware|presence|cosyvoice2|P3+A\endcsname{0}
\expandafter\def\csname cvd@ext1.ext1|neg_accept_calibrated|aware|presence|cosyvoice2|P3+A\endcsname{300}
\expandafter\def\csname cv@ext1.ext1|neg_accept_calibrated|aware|presence|cosyvoice2|P4a\endcsname{0}
\expandafter\def\csname cvn@ext1.ext1|neg_accept_calibrated|aware|presence|cosyvoice2|P4a\endcsname{0}
\expandafter\def\csname cvd@ext1.ext1|neg_accept_calibrated|aware|presence|cosyvoice2|P4a\endcsname{300}
\expandafter\def\csname cv@ext1.ext1|neg_accept_calibrated|aware|presence|cosyvoice2|P4a+A\endcsname{0}
\expandafter\def\csname cvn@ext1.ext1|neg_accept_calibrated|aware|presence|cosyvoice2|P4a+A\endcsname{0}
\expandafter\def\csname cvd@ext1.ext1|neg_accept_calibrated|aware|presence|cosyvoice2|P4a+A\endcsname{300}
\expandafter\def\csname cv@ext1.ext1|neg_accept_calibrated|aware|presence|f5tts|C0\endcsname{0}
\expandafter\def\csname cvn@ext1.ext1|neg_accept_calibrated|aware|presence|f5tts|C0\endcsname{0}
\expandafter\def\csname cvd@ext1.ext1|neg_accept_calibrated|aware|presence|f5tts|C0\endcsname{298}
\expandafter\def\csname cv@ext1.ext1|neg_accept_calibrated|aware|presence|f5tts|P1\endcsname{0}
\expandafter\def\csname cvn@ext1.ext1|neg_accept_calibrated|aware|presence|f5tts|P1\endcsname{0}
\expandafter\def\csname cvd@ext1.ext1|neg_accept_calibrated|aware|presence|f5tts|P1\endcsname{298}
\expandafter\def\csname cv@ext1.ext1|neg_accept_calibrated|aware|presence|f5tts|P1+A\endcsname{0}
\expandafter\def\csname cvn@ext1.ext1|neg_accept_calibrated|aware|presence|f5tts|P1+A\endcsname{0}
\expandafter\def\csname cvd@ext1.ext1|neg_accept_calibrated|aware|presence|f5tts|P1+A\endcsname{298}
\expandafter\def\csname cv@ext1.ext1|neg_accept_calibrated|aware|presence|f5tts|P2\endcsname{0.0034}
\expandafter\def\csname cvn@ext1.ext1|neg_accept_calibrated|aware|presence|f5tts|P2\endcsname{1}
\expandafter\def\csname cvd@ext1.ext1|neg_accept_calibrated|aware|presence|f5tts|P2\endcsname{298}
\expandafter\def\csname cv@ext1.ext1|neg_accept_calibrated|aware|presence|f5tts|P2+A\endcsname{0}
\expandafter\def\csname cvn@ext1.ext1|neg_accept_calibrated|aware|presence|f5tts|P2+A\endcsname{0}
\expandafter\def\csname cvd@ext1.ext1|neg_accept_calibrated|aware|presence|f5tts|P2+A\endcsname{298}
\expandafter\def\csname cv@ext1.ext1|neg_accept_calibrated|aware|presence|f5tts|P3\endcsname{0.0034}
\expandafter\def\csname cvn@ext1.ext1|neg_accept_calibrated|aware|presence|f5tts|P3\endcsname{1}
\expandafter\def\csname cvd@ext1.ext1|neg_accept_calibrated|aware|presence|f5tts|P3\endcsname{298}
\expandafter\def\csname cv@ext1.ext1|neg_accept_calibrated|aware|presence|f5tts|P3+A\endcsname{0}
\expandafter\def\csname cvn@ext1.ext1|neg_accept_calibrated|aware|presence|f5tts|P3+A\endcsname{0}
\expandafter\def\csname cvd@ext1.ext1|neg_accept_calibrated|aware|presence|f5tts|P3+A\endcsname{298}
\expandafter\def\csname cv@ext1.ext1|neg_accept_calibrated|aware|presence|f5tts|P4a\endcsname{0}
\expandafter\def\csname cvn@ext1.ext1|neg_accept_calibrated|aware|presence|f5tts|P4a\endcsname{0}
\expandafter\def\csname cvd@ext1.ext1|neg_accept_calibrated|aware|presence|f5tts|P4a\endcsname{298}
\expandafter\def\csname cv@ext1.ext1|neg_accept_calibrated|aware|presence|f5tts|P4a+A\endcsname{0}
\expandafter\def\csname cvn@ext1.ext1|neg_accept_calibrated|aware|presence|f5tts|P4a+A\endcsname{0}
\expandafter\def\csname cvd@ext1.ext1|neg_accept_calibrated|aware|presence|f5tts|P4a+A\endcsname{298}
\expandafter\def\csname cv@ext1.ext1|neg_accept_calibrated|craw|payload10|chatterbox|C0\endcsname{0}
\expandafter\def\csname cvn@ext1.ext1|neg_accept_calibrated|craw|payload10|chatterbox|C0\endcsname{0}
\expandafter\def\csname cvd@ext1.ext1|neg_accept_calibrated|craw|payload10|chatterbox|C0\endcsname{300}
\expandafter\def\csname cv@ext1.ext1|neg_accept_calibrated|craw|payload10|chatterbox|P1\endcsname{0}
\expandafter\def\csname cvn@ext1.ext1|neg_accept_calibrated|craw|payload10|chatterbox|P1\endcsname{0}
\expandafter\def\csname cvd@ext1.ext1|neg_accept_calibrated|craw|payload10|chatterbox|P1\endcsname{300}
\expandafter\def\csname cv@ext1.ext1|neg_accept_calibrated|craw|payload10|chatterbox|P1+A\endcsname{0}
\expandafter\def\csname cvn@ext1.ext1|neg_accept_calibrated|craw|payload10|chatterbox|P1+A\endcsname{0}
\expandafter\def\csname cvd@ext1.ext1|neg_accept_calibrated|craw|payload10|chatterbox|P1+A\endcsname{300}
\expandafter\def\csname cv@ext1.ext1|neg_accept_calibrated|craw|payload10|chatterbox|P2\endcsname{0}
\expandafter\def\csname cvn@ext1.ext1|neg_accept_calibrated|craw|payload10|chatterbox|P2\endcsname{0}
\expandafter\def\csname cvd@ext1.ext1|neg_accept_calibrated|craw|payload10|chatterbox|P2\endcsname{300}
\expandafter\def\csname cv@ext1.ext1|neg_accept_calibrated|craw|payload10|chatterbox|P2+A\endcsname{0.0033}
\expandafter\def\csname cvn@ext1.ext1|neg_accept_calibrated|craw|payload10|chatterbox|P2+A\endcsname{1}
\expandafter\def\csname cvd@ext1.ext1|neg_accept_calibrated|craw|payload10|chatterbox|P2+A\endcsname{300}
\expandafter\def\csname cv@ext1.ext1|neg_accept_calibrated|craw|payload10|chatterbox|P3\endcsname{0}
\expandafter\def\csname cvn@ext1.ext1|neg_accept_calibrated|craw|payload10|chatterbox|P3\endcsname{0}
\expandafter\def\csname cvd@ext1.ext1|neg_accept_calibrated|craw|payload10|chatterbox|P3\endcsname{300}
\expandafter\def\csname cv@ext1.ext1|neg_accept_calibrated|craw|payload10|chatterbox|P3+A\endcsname{0}
\expandafter\def\csname cvn@ext1.ext1|neg_accept_calibrated|craw|payload10|chatterbox|P3+A\endcsname{0}
\expandafter\def\csname cvd@ext1.ext1|neg_accept_calibrated|craw|payload10|chatterbox|P3+A\endcsname{300}
\expandafter\def\csname cv@ext1.ext1|neg_accept_calibrated|craw|payload10|chatterbox|P4a\endcsname{0}
\expandafter\def\csname cvn@ext1.ext1|neg_accept_calibrated|craw|payload10|chatterbox|P4a\endcsname{0}
\expandafter\def\csname cvd@ext1.ext1|neg_accept_calibrated|craw|payload10|chatterbox|P4a\endcsname{300}
\expandafter\def\csname cv@ext1.ext1|neg_accept_calibrated|craw|payload10|chatterbox|P4a+A\endcsname{0}
\expandafter\def\csname cvn@ext1.ext1|neg_accept_calibrated|craw|payload10|chatterbox|P4a+A\endcsname{0}
\expandafter\def\csname cvd@ext1.ext1|neg_accept_calibrated|craw|payload10|chatterbox|P4a+A\endcsname{300}
\expandafter\def\csname cv@ext1.ext1|neg_accept_calibrated|craw|payload10|cosyvoice2|C0\endcsname{0}
\expandafter\def\csname cvn@ext1.ext1|neg_accept_calibrated|craw|payload10|cosyvoice2|C0\endcsname{0}
\expandafter\def\csname cvd@ext1.ext1|neg_accept_calibrated|craw|payload10|cosyvoice2|C0\endcsname{300}
\expandafter\def\csname cv@ext1.ext1|neg_accept_calibrated|craw|payload10|cosyvoice2|P1\endcsname{0}
\expandafter\def\csname cvn@ext1.ext1|neg_accept_calibrated|craw|payload10|cosyvoice2|P1\endcsname{0}
\expandafter\def\csname cvd@ext1.ext1|neg_accept_calibrated|craw|payload10|cosyvoice2|P1\endcsname{300}
\expandafter\def\csname cv@ext1.ext1|neg_accept_calibrated|craw|payload10|cosyvoice2|P1+A\endcsname{0}
\expandafter\def\csname cvn@ext1.ext1|neg_accept_calibrated|craw|payload10|cosyvoice2|P1+A\endcsname{0}
\expandafter\def\csname cvd@ext1.ext1|neg_accept_calibrated|craw|payload10|cosyvoice2|P1+A\endcsname{300}
\expandafter\def\csname cv@ext1.ext1|neg_accept_calibrated|craw|payload10|cosyvoice2|P2\endcsname{0}
\expandafter\def\csname cvn@ext1.ext1|neg_accept_calibrated|craw|payload10|cosyvoice2|P2\endcsname{0}
\expandafter\def\csname cvd@ext1.ext1|neg_accept_calibrated|craw|payload10|cosyvoice2|P2\endcsname{300}
\expandafter\def\csname cv@ext1.ext1|neg_accept_calibrated|craw|payload10|cosyvoice2|P2+A\endcsname{0.0033}
\expandafter\def\csname cvn@ext1.ext1|neg_accept_calibrated|craw|payload10|cosyvoice2|P2+A\endcsname{1}
\expandafter\def\csname cvd@ext1.ext1|neg_accept_calibrated|craw|payload10|cosyvoice2|P2+A\endcsname{300}
\expandafter\def\csname cv@ext1.ext1|neg_accept_calibrated|craw|payload10|cosyvoice2|P3\endcsname{0}
\expandafter\def\csname cvn@ext1.ext1|neg_accept_calibrated|craw|payload10|cosyvoice2|P3\endcsname{0}
\expandafter\def\csname cvd@ext1.ext1|neg_accept_calibrated|craw|payload10|cosyvoice2|P3\endcsname{300}
\expandafter\def\csname cv@ext1.ext1|neg_accept_calibrated|craw|payload10|cosyvoice2|P3+A\endcsname{0}
\expandafter\def\csname cvn@ext1.ext1|neg_accept_calibrated|craw|payload10|cosyvoice2|P3+A\endcsname{0}
\expandafter\def\csname cvd@ext1.ext1|neg_accept_calibrated|craw|payload10|cosyvoice2|P3+A\endcsname{300}
\expandafter\def\csname cv@ext1.ext1|neg_accept_calibrated|craw|payload10|cosyvoice2|P4a\endcsname{0}
\expandafter\def\csname cvn@ext1.ext1|neg_accept_calibrated|craw|payload10|cosyvoice2|P4a\endcsname{0}
\expandafter\def\csname cvd@ext1.ext1|neg_accept_calibrated|craw|payload10|cosyvoice2|P4a\endcsname{300}
\expandafter\def\csname cv@ext1.ext1|neg_accept_calibrated|craw|payload10|cosyvoice2|P4a+A\endcsname{0.0033}
\expandafter\def\csname cvn@ext1.ext1|neg_accept_calibrated|craw|payload10|cosyvoice2|P4a+A\endcsname{1}
\expandafter\def\csname cvd@ext1.ext1|neg_accept_calibrated|craw|payload10|cosyvoice2|P4a+A\endcsname{300}
\expandafter\def\csname cv@ext1.ext1|neg_accept_calibrated|craw|payload10|f5tts|C0\endcsname{0}
\expandafter\def\csname cvn@ext1.ext1|neg_accept_calibrated|craw|payload10|f5tts|C0\endcsname{0}
\expandafter\def\csname cvd@ext1.ext1|neg_accept_calibrated|craw|payload10|f5tts|C0\endcsname{298}
\expandafter\def\csname cv@ext1.ext1|neg_accept_calibrated|craw|payload10|f5tts|P1\endcsname{0}
\expandafter\def\csname cvn@ext1.ext1|neg_accept_calibrated|craw|payload10|f5tts|P1\endcsname{0}
\expandafter\def\csname cvd@ext1.ext1|neg_accept_calibrated|craw|payload10|f5tts|P1\endcsname{298}
\expandafter\def\csname cv@ext1.ext1|neg_accept_calibrated|craw|payload10|f5tts|P1+A\endcsname{0}
\expandafter\def\csname cvn@ext1.ext1|neg_accept_calibrated|craw|payload10|f5tts|P1+A\endcsname{0}
\expandafter\def\csname cvd@ext1.ext1|neg_accept_calibrated|craw|payload10|f5tts|P1+A\endcsname{298}
\expandafter\def\csname cv@ext1.ext1|neg_accept_calibrated|craw|payload10|f5tts|P2\endcsname{0}
\expandafter\def\csname cvn@ext1.ext1|neg_accept_calibrated|craw|payload10|f5tts|P2\endcsname{0}
\expandafter\def\csname cvd@ext1.ext1|neg_accept_calibrated|craw|payload10|f5tts|P2\endcsname{298}
\expandafter\def\csname cv@ext1.ext1|neg_accept_calibrated|craw|payload10|f5tts|P2+A\endcsname{0}
\expandafter\def\csname cvn@ext1.ext1|neg_accept_calibrated|craw|payload10|f5tts|P2+A\endcsname{0}
\expandafter\def\csname cvd@ext1.ext1|neg_accept_calibrated|craw|payload10|f5tts|P2+A\endcsname{298}
\expandafter\def\csname cv@ext1.ext1|neg_accept_calibrated|craw|payload10|f5tts|P3\endcsname{0}
\expandafter\def\csname cvn@ext1.ext1|neg_accept_calibrated|craw|payload10|f5tts|P3\endcsname{0}
\expandafter\def\csname cvd@ext1.ext1|neg_accept_calibrated|craw|payload10|f5tts|P3\endcsname{298}
\expandafter\def\csname cv@ext1.ext1|neg_accept_calibrated|craw|payload10|f5tts|P3+A\endcsname{0}
\expandafter\def\csname cvn@ext1.ext1|neg_accept_calibrated|craw|payload10|f5tts|P3+A\endcsname{0}
\expandafter\def\csname cvd@ext1.ext1|neg_accept_calibrated|craw|payload10|f5tts|P3+A\endcsname{298}
\expandafter\def\csname cv@ext1.ext1|neg_accept_calibrated|craw|payload10|f5tts|P4a\endcsname{0}
\expandafter\def\csname cvn@ext1.ext1|neg_accept_calibrated|craw|payload10|f5tts|P4a\endcsname{0}
\expandafter\def\csname cvd@ext1.ext1|neg_accept_calibrated|craw|payload10|f5tts|P4a\endcsname{298}
\expandafter\def\csname cv@ext1.ext1|neg_accept_calibrated|craw|payload10|f5tts|P4a+A\endcsname{0}
\expandafter\def\csname cvn@ext1.ext1|neg_accept_calibrated|craw|payload10|f5tts|P4a+A\endcsname{0}
\expandafter\def\csname cvd@ext1.ext1|neg_accept_calibrated|craw|payload10|f5tts|P4a+A\endcsname{298}
\expandafter\def\csname cv@ext1.ext1|neg_accept_calibrated|perth|presence|chatterbox|C0\endcsname{0}
\expandafter\def\csname cvn@ext1.ext1|neg_accept_calibrated|perth|presence|chatterbox|C0\endcsname{0}
\expandafter\def\csname cvd@ext1.ext1|neg_accept_calibrated|perth|presence|chatterbox|C0\endcsname{300}
\expandafter\def\csname cv@ext1.ext1|neg_accept_calibrated|perth|presence|chatterbox|P1\endcsname{0}
\expandafter\def\csname cvn@ext1.ext1|neg_accept_calibrated|perth|presence|chatterbox|P1\endcsname{0}
\expandafter\def\csname cvd@ext1.ext1|neg_accept_calibrated|perth|presence|chatterbox|P1\endcsname{300}
\expandafter\def\csname cv@ext1.ext1|neg_accept_calibrated|perth|presence|chatterbox|P1+A\endcsname{0}
\expandafter\def\csname cvn@ext1.ext1|neg_accept_calibrated|perth|presence|chatterbox|P1+A\endcsname{0}
\expandafter\def\csname cvd@ext1.ext1|neg_accept_calibrated|perth|presence|chatterbox|P1+A\endcsname{300}
\expandafter\def\csname cv@ext1.ext1|neg_accept_calibrated|perth|presence|chatterbox|P2\endcsname{0}
\expandafter\def\csname cvn@ext1.ext1|neg_accept_calibrated|perth|presence|chatterbox|P2\endcsname{0}
\expandafter\def\csname cvd@ext1.ext1|neg_accept_calibrated|perth|presence|chatterbox|P2\endcsname{300}
\expandafter\def\csname cv@ext1.ext1|neg_accept_calibrated|perth|presence|chatterbox|P2+A\endcsname{0}
\expandafter\def\csname cvn@ext1.ext1|neg_accept_calibrated|perth|presence|chatterbox|P2+A\endcsname{0}
\expandafter\def\csname cvd@ext1.ext1|neg_accept_calibrated|perth|presence|chatterbox|P2+A\endcsname{300}
\expandafter\def\csname cv@ext1.ext1|neg_accept_calibrated|perth|presence|chatterbox|P3\endcsname{0}
\expandafter\def\csname cvn@ext1.ext1|neg_accept_calibrated|perth|presence|chatterbox|P3\endcsname{0}
\expandafter\def\csname cvd@ext1.ext1|neg_accept_calibrated|perth|presence|chatterbox|P3\endcsname{300}
\expandafter\def\csname cv@ext1.ext1|neg_accept_calibrated|perth|presence|chatterbox|P3+A\endcsname{0}
\expandafter\def\csname cvn@ext1.ext1|neg_accept_calibrated|perth|presence|chatterbox|P3+A\endcsname{0}
\expandafter\def\csname cvd@ext1.ext1|neg_accept_calibrated|perth|presence|chatterbox|P3+A\endcsname{300}
\expandafter\def\csname cv@ext1.ext1|neg_accept_calibrated|perth|presence|chatterbox|P4a\endcsname{0}
\expandafter\def\csname cvn@ext1.ext1|neg_accept_calibrated|perth|presence|chatterbox|P4a\endcsname{0}
\expandafter\def\csname cvd@ext1.ext1|neg_accept_calibrated|perth|presence|chatterbox|P4a\endcsname{300}
\expandafter\def\csname cv@ext1.ext1|neg_accept_calibrated|perth|presence|chatterbox|P4a+A\endcsname{0}
\expandafter\def\csname cvn@ext1.ext1|neg_accept_calibrated|perth|presence|chatterbox|P4a+A\endcsname{0}
\expandafter\def\csname cvd@ext1.ext1|neg_accept_calibrated|perth|presence|chatterbox|P4a+A\endcsname{300}
\expandafter\def\csname cv@ext1.ext1|neg_accept_calibrated|perth|presence|cosyvoice2|C0\endcsname{0}
\expandafter\def\csname cvn@ext1.ext1|neg_accept_calibrated|perth|presence|cosyvoice2|C0\endcsname{0}
\expandafter\def\csname cvd@ext1.ext1|neg_accept_calibrated|perth|presence|cosyvoice2|C0\endcsname{300}
\expandafter\def\csname cv@ext1.ext1|neg_accept_calibrated|perth|presence|cosyvoice2|P1\endcsname{0}
\expandafter\def\csname cvn@ext1.ext1|neg_accept_calibrated|perth|presence|cosyvoice2|P1\endcsname{0}
\expandafter\def\csname cvd@ext1.ext1|neg_accept_calibrated|perth|presence|cosyvoice2|P1\endcsname{300}
\expandafter\def\csname cv@ext1.ext1|neg_accept_calibrated|perth|presence|cosyvoice2|P1+A\endcsname{0}
\expandafter\def\csname cvn@ext1.ext1|neg_accept_calibrated|perth|presence|cosyvoice2|P1+A\endcsname{0}
\expandafter\def\csname cvd@ext1.ext1|neg_accept_calibrated|perth|presence|cosyvoice2|P1+A\endcsname{300}
\expandafter\def\csname cv@ext1.ext1|neg_accept_calibrated|perth|presence|cosyvoice2|P2\endcsname{0}
\expandafter\def\csname cvn@ext1.ext1|neg_accept_calibrated|perth|presence|cosyvoice2|P2\endcsname{0}
\expandafter\def\csname cvd@ext1.ext1|neg_accept_calibrated|perth|presence|cosyvoice2|P2\endcsname{300}
\expandafter\def\csname cv@ext1.ext1|neg_accept_calibrated|perth|presence|cosyvoice2|P2+A\endcsname{0}
\expandafter\def\csname cvn@ext1.ext1|neg_accept_calibrated|perth|presence|cosyvoice2|P2+A\endcsname{0}
\expandafter\def\csname cvd@ext1.ext1|neg_accept_calibrated|perth|presence|cosyvoice2|P2+A\endcsname{300}
\expandafter\def\csname cv@ext1.ext1|neg_accept_calibrated|perth|presence|cosyvoice2|P3\endcsname{0}
\expandafter\def\csname cvn@ext1.ext1|neg_accept_calibrated|perth|presence|cosyvoice2|P3\endcsname{0}
\expandafter\def\csname cvd@ext1.ext1|neg_accept_calibrated|perth|presence|cosyvoice2|P3\endcsname{300}
\expandafter\def\csname cv@ext1.ext1|neg_accept_calibrated|perth|presence|cosyvoice2|P3+A\endcsname{0}
\expandafter\def\csname cvn@ext1.ext1|neg_accept_calibrated|perth|presence|cosyvoice2|P3+A\endcsname{0}
\expandafter\def\csname cvd@ext1.ext1|neg_accept_calibrated|perth|presence|cosyvoice2|P3+A\endcsname{300}
\expandafter\def\csname cv@ext1.ext1|neg_accept_calibrated|perth|presence|cosyvoice2|P4a\endcsname{0}
\expandafter\def\csname cvn@ext1.ext1|neg_accept_calibrated|perth|presence|cosyvoice2|P4a\endcsname{0}
\expandafter\def\csname cvd@ext1.ext1|neg_accept_calibrated|perth|presence|cosyvoice2|P4a\endcsname{300}
\expandafter\def\csname cv@ext1.ext1|neg_accept_calibrated|perth|presence|cosyvoice2|P4a+A\endcsname{0}
\expandafter\def\csname cvn@ext1.ext1|neg_accept_calibrated|perth|presence|cosyvoice2|P4a+A\endcsname{0}
\expandafter\def\csname cvd@ext1.ext1|neg_accept_calibrated|perth|presence|cosyvoice2|P4a+A\endcsname{300}
\expandafter\def\csname cv@ext1.ext1|neg_accept_calibrated|perth|presence|f5tts|C0\endcsname{0}
\expandafter\def\csname cvn@ext1.ext1|neg_accept_calibrated|perth|presence|f5tts|C0\endcsname{0}
\expandafter\def\csname cvd@ext1.ext1|neg_accept_calibrated|perth|presence|f5tts|C0\endcsname{298}
\expandafter\def\csname cv@ext1.ext1|neg_accept_calibrated|perth|presence|f5tts|P1\endcsname{0}
\expandafter\def\csname cvn@ext1.ext1|neg_accept_calibrated|perth|presence|f5tts|P1\endcsname{0}
\expandafter\def\csname cvd@ext1.ext1|neg_accept_calibrated|perth|presence|f5tts|P1\endcsname{298}
\expandafter\def\csname cv@ext1.ext1|neg_accept_calibrated|perth|presence|f5tts|P1+A\endcsname{0}
\expandafter\def\csname cvn@ext1.ext1|neg_accept_calibrated|perth|presence|f5tts|P1+A\endcsname{0}
\expandafter\def\csname cvd@ext1.ext1|neg_accept_calibrated|perth|presence|f5tts|P1+A\endcsname{298}
\expandafter\def\csname cv@ext1.ext1|neg_accept_calibrated|perth|presence|f5tts|P2\endcsname{0}
\expandafter\def\csname cvn@ext1.ext1|neg_accept_calibrated|perth|presence|f5tts|P2\endcsname{0}
\expandafter\def\csname cvd@ext1.ext1|neg_accept_calibrated|perth|presence|f5tts|P2\endcsname{298}
\expandafter\def\csname cv@ext1.ext1|neg_accept_calibrated|perth|presence|f5tts|P2+A\endcsname{0}
\expandafter\def\csname cvn@ext1.ext1|neg_accept_calibrated|perth|presence|f5tts|P2+A\endcsname{0}
\expandafter\def\csname cvd@ext1.ext1|neg_accept_calibrated|perth|presence|f5tts|P2+A\endcsname{298}
\expandafter\def\csname cv@ext1.ext1|neg_accept_calibrated|perth|presence|f5tts|P3\endcsname{0}
\expandafter\def\csname cvn@ext1.ext1|neg_accept_calibrated|perth|presence|f5tts|P3\endcsname{0}
\expandafter\def\csname cvd@ext1.ext1|neg_accept_calibrated|perth|presence|f5tts|P3\endcsname{298}
\expandafter\def\csname cv@ext1.ext1|neg_accept_calibrated|perth|presence|f5tts|P3+A\endcsname{0}
\expandafter\def\csname cvn@ext1.ext1|neg_accept_calibrated|perth|presence|f5tts|P3+A\endcsname{0}
\expandafter\def\csname cvd@ext1.ext1|neg_accept_calibrated|perth|presence|f5tts|P3+A\endcsname{298}
\expandafter\def\csname cv@ext1.ext1|neg_accept_calibrated|perth|presence|f5tts|P4a\endcsname{0}
\expandafter\def\csname cvn@ext1.ext1|neg_accept_calibrated|perth|presence|f5tts|P4a\endcsname{0}
\expandafter\def\csname cvd@ext1.ext1|neg_accept_calibrated|perth|presence|f5tts|P4a\endcsname{298}
\expandafter\def\csname cv@ext1.ext1|neg_accept_calibrated|perth|presence|f5tts|P4a+A\endcsname{0}
\expandafter\def\csname cvn@ext1.ext1|neg_accept_calibrated|perth|presence|f5tts|P4a+A\endcsname{0}
\expandafter\def\csname cvd@ext1.ext1|neg_accept_calibrated|perth|presence|f5tts|P4a+A\endcsname{298}
\expandafter\def\csname cv@ext1.ext1|neg_accept_calibrated|timbre|payload10|chatterbox|C0\endcsname{0.0033}
\expandafter\def\csname cvn@ext1.ext1|neg_accept_calibrated|timbre|payload10|chatterbox|C0\endcsname{1}
\expandafter\def\csname cvd@ext1.ext1|neg_accept_calibrated|timbre|payload10|chatterbox|C0\endcsname{300}
\expandafter\def\csname cv@ext1.ext1|neg_accept_calibrated|timbre|payload10|chatterbox|P1\endcsname{0}
\expandafter\def\csname cvn@ext1.ext1|neg_accept_calibrated|timbre|payload10|chatterbox|P1\endcsname{0}
\expandafter\def\csname cvd@ext1.ext1|neg_accept_calibrated|timbre|payload10|chatterbox|P1\endcsname{300}
\expandafter\def\csname cv@ext1.ext1|neg_accept_calibrated|timbre|payload10|chatterbox|P1+A\endcsname{0.0033}
\expandafter\def\csname cvn@ext1.ext1|neg_accept_calibrated|timbre|payload10|chatterbox|P1+A\endcsname{1}
\expandafter\def\csname cvd@ext1.ext1|neg_accept_calibrated|timbre|payload10|chatterbox|P1+A\endcsname{300}
\expandafter\def\csname cv@ext1.ext1|neg_accept_calibrated|timbre|payload10|chatterbox|P2\endcsname{0}
\expandafter\def\csname cvn@ext1.ext1|neg_accept_calibrated|timbre|payload10|chatterbox|P2\endcsname{0}
\expandafter\def\csname cvd@ext1.ext1|neg_accept_calibrated|timbre|payload10|chatterbox|P2\endcsname{300}
\expandafter\def\csname cv@ext1.ext1|neg_accept_calibrated|timbre|payload10|chatterbox|P2+A\endcsname{0}
\expandafter\def\csname cvn@ext1.ext1|neg_accept_calibrated|timbre|payload10|chatterbox|P2+A\endcsname{0}
\expandafter\def\csname cvd@ext1.ext1|neg_accept_calibrated|timbre|payload10|chatterbox|P2+A\endcsname{300}
\expandafter\def\csname cv@ext1.ext1|neg_accept_calibrated|timbre|payload10|chatterbox|P3\endcsname{0}
\expandafter\def\csname cvn@ext1.ext1|neg_accept_calibrated|timbre|payload10|chatterbox|P3\endcsname{0}
\expandafter\def\csname cvd@ext1.ext1|neg_accept_calibrated|timbre|payload10|chatterbox|P3\endcsname{300}
\expandafter\def\csname cv@ext1.ext1|neg_accept_calibrated|timbre|payload10|chatterbox|P3+A\endcsname{0}
\expandafter\def\csname cvn@ext1.ext1|neg_accept_calibrated|timbre|payload10|chatterbox|P3+A\endcsname{0}
\expandafter\def\csname cvd@ext1.ext1|neg_accept_calibrated|timbre|payload10|chatterbox|P3+A\endcsname{300}
\expandafter\def\csname cv@ext1.ext1|neg_accept_calibrated|timbre|payload10|chatterbox|P4a\endcsname{0}
\expandafter\def\csname cvn@ext1.ext1|neg_accept_calibrated|timbre|payload10|chatterbox|P4a\endcsname{0}
\expandafter\def\csname cvd@ext1.ext1|neg_accept_calibrated|timbre|payload10|chatterbox|P4a\endcsname{300}
\expandafter\def\csname cv@ext1.ext1|neg_accept_calibrated|timbre|payload10|chatterbox|P4a+A\endcsname{0}
\expandafter\def\csname cvn@ext1.ext1|neg_accept_calibrated|timbre|payload10|chatterbox|P4a+A\endcsname{0}
\expandafter\def\csname cvd@ext1.ext1|neg_accept_calibrated|timbre|payload10|chatterbox|P4a+A\endcsname{300}
\expandafter\def\csname cv@ext1.ext1|neg_accept_calibrated|timbre|payload10|cosyvoice2|C0\endcsname{0}
\expandafter\def\csname cvn@ext1.ext1|neg_accept_calibrated|timbre|payload10|cosyvoice2|C0\endcsname{0}
\expandafter\def\csname cvd@ext1.ext1|neg_accept_calibrated|timbre|payload10|cosyvoice2|C0\endcsname{300}
\expandafter\def\csname cv@ext1.ext1|neg_accept_calibrated|timbre|payload10|cosyvoice2|P1\endcsname{0}
\expandafter\def\csname cvn@ext1.ext1|neg_accept_calibrated|timbre|payload10|cosyvoice2|P1\endcsname{0}
\expandafter\def\csname cvd@ext1.ext1|neg_accept_calibrated|timbre|payload10|cosyvoice2|P1\endcsname{300}
\expandafter\def\csname cv@ext1.ext1|neg_accept_calibrated|timbre|payload10|cosyvoice2|P1+A\endcsname{0}
\expandafter\def\csname cvn@ext1.ext1|neg_accept_calibrated|timbre|payload10|cosyvoice2|P1+A\endcsname{0}
\expandafter\def\csname cvd@ext1.ext1|neg_accept_calibrated|timbre|payload10|cosyvoice2|P1+A\endcsname{300}
\expandafter\def\csname cv@ext1.ext1|neg_accept_calibrated|timbre|payload10|cosyvoice2|P2\endcsname{0}
\expandafter\def\csname cvn@ext1.ext1|neg_accept_calibrated|timbre|payload10|cosyvoice2|P2\endcsname{0}
\expandafter\def\csname cvd@ext1.ext1|neg_accept_calibrated|timbre|payload10|cosyvoice2|P2\endcsname{300}
\expandafter\def\csname cv@ext1.ext1|neg_accept_calibrated|timbre|payload10|cosyvoice2|P2+A\endcsname{0}
\expandafter\def\csname cvn@ext1.ext1|neg_accept_calibrated|timbre|payload10|cosyvoice2|P2+A\endcsname{0}
\expandafter\def\csname cvd@ext1.ext1|neg_accept_calibrated|timbre|payload10|cosyvoice2|P2+A\endcsname{300}
\expandafter\def\csname cv@ext1.ext1|neg_accept_calibrated|timbre|payload10|cosyvoice2|P3\endcsname{0}
\expandafter\def\csname cvn@ext1.ext1|neg_accept_calibrated|timbre|payload10|cosyvoice2|P3\endcsname{0}
\expandafter\def\csname cvd@ext1.ext1|neg_accept_calibrated|timbre|payload10|cosyvoice2|P3\endcsname{300}
\expandafter\def\csname cv@ext1.ext1|neg_accept_calibrated|timbre|payload10|cosyvoice2|P3+A\endcsname{0}
\expandafter\def\csname cvn@ext1.ext1|neg_accept_calibrated|timbre|payload10|cosyvoice2|P3+A\endcsname{0}
\expandafter\def\csname cvd@ext1.ext1|neg_accept_calibrated|timbre|payload10|cosyvoice2|P3+A\endcsname{300}
\expandafter\def\csname cv@ext1.ext1|neg_accept_calibrated|timbre|payload10|cosyvoice2|P4a\endcsname{0}
\expandafter\def\csname cvn@ext1.ext1|neg_accept_calibrated|timbre|payload10|cosyvoice2|P4a\endcsname{0}
\expandafter\def\csname cvd@ext1.ext1|neg_accept_calibrated|timbre|payload10|cosyvoice2|P4a\endcsname{300}
\expandafter\def\csname cv@ext1.ext1|neg_accept_calibrated|timbre|payload10|cosyvoice2|P4a+A\endcsname{0}
\expandafter\def\csname cvn@ext1.ext1|neg_accept_calibrated|timbre|payload10|cosyvoice2|P4a+A\endcsname{0}
\expandafter\def\csname cvd@ext1.ext1|neg_accept_calibrated|timbre|payload10|cosyvoice2|P4a+A\endcsname{300}
\expandafter\def\csname cv@ext1.ext1|neg_accept_calibrated|timbre|payload10|f5tts|C0\endcsname{0}
\expandafter\def\csname cvn@ext1.ext1|neg_accept_calibrated|timbre|payload10|f5tts|C0\endcsname{0}
\expandafter\def\csname cvd@ext1.ext1|neg_accept_calibrated|timbre|payload10|f5tts|C0\endcsname{298}
\expandafter\def\csname cv@ext1.ext1|neg_accept_calibrated|timbre|payload10|f5tts|P1\endcsname{0}
\expandafter\def\csname cvn@ext1.ext1|neg_accept_calibrated|timbre|payload10|f5tts|P1\endcsname{0}
\expandafter\def\csname cvd@ext1.ext1|neg_accept_calibrated|timbre|payload10|f5tts|P1\endcsname{298}
\expandafter\def\csname cv@ext1.ext1|neg_accept_calibrated|timbre|payload10|f5tts|P1+A\endcsname{0}
\expandafter\def\csname cvn@ext1.ext1|neg_accept_calibrated|timbre|payload10|f5tts|P1+A\endcsname{0}
\expandafter\def\csname cvd@ext1.ext1|neg_accept_calibrated|timbre|payload10|f5tts|P1+A\endcsname{298}
\expandafter\def\csname cv@ext1.ext1|neg_accept_calibrated|timbre|payload10|f5tts|P2\endcsname{0}
\expandafter\def\csname cvn@ext1.ext1|neg_accept_calibrated|timbre|payload10|f5tts|P2\endcsname{0}
\expandafter\def\csname cvd@ext1.ext1|neg_accept_calibrated|timbre|payload10|f5tts|P2\endcsname{298}
\expandafter\def\csname cv@ext1.ext1|neg_accept_calibrated|timbre|payload10|f5tts|P2+A\endcsname{0}
\expandafter\def\csname cvn@ext1.ext1|neg_accept_calibrated|timbre|payload10|f5tts|P2+A\endcsname{0}
\expandafter\def\csname cvd@ext1.ext1|neg_accept_calibrated|timbre|payload10|f5tts|P2+A\endcsname{298}
\expandafter\def\csname cv@ext1.ext1|neg_accept_calibrated|timbre|payload10|f5tts|P3\endcsname{0}
\expandafter\def\csname cvn@ext1.ext1|neg_accept_calibrated|timbre|payload10|f5tts|P3\endcsname{0}
\expandafter\def\csname cvd@ext1.ext1|neg_accept_calibrated|timbre|payload10|f5tts|P3\endcsname{298}
\expandafter\def\csname cv@ext1.ext1|neg_accept_calibrated|timbre|payload10|f5tts|P3+A\endcsname{0}
\expandafter\def\csname cvn@ext1.ext1|neg_accept_calibrated|timbre|payload10|f5tts|P3+A\endcsname{0}
\expandafter\def\csname cvd@ext1.ext1|neg_accept_calibrated|timbre|payload10|f5tts|P3+A\endcsname{298}
\expandafter\def\csname cv@ext1.ext1|neg_accept_calibrated|timbre|payload10|f5tts|P4a\endcsname{0.0034}
\expandafter\def\csname cvn@ext1.ext1|neg_accept_calibrated|timbre|payload10|f5tts|P4a\endcsname{1}
\expandafter\def\csname cvd@ext1.ext1|neg_accept_calibrated|timbre|payload10|f5tts|P4a\endcsname{298}
\expandafter\def\csname cv@ext1.ext1|neg_accept_calibrated|timbre|payload10|f5tts|P4a+A\endcsname{0.0034}
\expandafter\def\csname cvn@ext1.ext1|neg_accept_calibrated|timbre|payload10|f5tts|P4a+A\endcsname{1}
\expandafter\def\csname cvd@ext1.ext1|neg_accept_calibrated|timbre|payload10|f5tts|P4a+A\endcsname{298}
\expandafter\def\csname cv@ext1.ext1|neg_accept_default|audioseal_base|chatterbox|C0\endcsname{0}
\expandafter\def\csname cvn@ext1.ext1|neg_accept_default|audioseal_base|chatterbox|C0\endcsname{0}
\expandafter\def\csname cvd@ext1.ext1|neg_accept_default|audioseal_base|chatterbox|C0\endcsname{300}
\expandafter\def\csname cv@ext1.ext1|neg_accept_default|audioseal_base|chatterbox|C1b\endcsname{0}
\expandafter\def\csname cvn@ext1.ext1|neg_accept_default|audioseal_base|chatterbox|C1b\endcsname{0}
\expandafter\def\csname cvd@ext1.ext1|neg_accept_default|audioseal_base|chatterbox|C1b\endcsname{300}
\expandafter\def\csname cv@ext1.ext1|neg_accept_default|audioseal_base|chatterbox|P1\endcsname{0}
\expandafter\def\csname cvn@ext1.ext1|neg_accept_default|audioseal_base|chatterbox|P1\endcsname{0}
\expandafter\def\csname cvd@ext1.ext1|neg_accept_default|audioseal_base|chatterbox|P1\endcsname{300}
\expandafter\def\csname cv@ext1.ext1|neg_accept_default|audioseal_base|chatterbox|P1+A\endcsname{0}
\expandafter\def\csname cvn@ext1.ext1|neg_accept_default|audioseal_base|chatterbox|P1+A\endcsname{0}
\expandafter\def\csname cvd@ext1.ext1|neg_accept_default|audioseal_base|chatterbox|P1+A\endcsname{300}
\expandafter\def\csname cv@ext1.ext1|neg_accept_default|audioseal_base|chatterbox|P2\endcsname{0}
\expandafter\def\csname cvn@ext1.ext1|neg_accept_default|audioseal_base|chatterbox|P2\endcsname{0}
\expandafter\def\csname cvd@ext1.ext1|neg_accept_default|audioseal_base|chatterbox|P2\endcsname{300}
\expandafter\def\csname cv@ext1.ext1|neg_accept_default|audioseal_base|chatterbox|P2+A\endcsname{0}
\expandafter\def\csname cvn@ext1.ext1|neg_accept_default|audioseal_base|chatterbox|P2+A\endcsname{0}
\expandafter\def\csname cvd@ext1.ext1|neg_accept_default|audioseal_base|chatterbox|P2+A\endcsname{300}
\expandafter\def\csname cv@ext1.ext1|neg_accept_default|audioseal_base|chatterbox|P3\endcsname{0}
\expandafter\def\csname cvn@ext1.ext1|neg_accept_default|audioseal_base|chatterbox|P3\endcsname{0}
\expandafter\def\csname cvd@ext1.ext1|neg_accept_default|audioseal_base|chatterbox|P3\endcsname{300}
\expandafter\def\csname cv@ext1.ext1|neg_accept_default|audioseal_base|chatterbox|P3+A\endcsname{0}
\expandafter\def\csname cvn@ext1.ext1|neg_accept_default|audioseal_base|chatterbox|P3+A\endcsname{0}
\expandafter\def\csname cvd@ext1.ext1|neg_accept_default|audioseal_base|chatterbox|P3+A\endcsname{300}
\expandafter\def\csname cv@ext1.ext1|neg_accept_default|audioseal_base|chatterbox|P4a\endcsname{0}
\expandafter\def\csname cvn@ext1.ext1|neg_accept_default|audioseal_base|chatterbox|P4a\endcsname{0}
\expandafter\def\csname cvd@ext1.ext1|neg_accept_default|audioseal_base|chatterbox|P4a\endcsname{300}
\expandafter\def\csname cv@ext1.ext1|neg_accept_default|audioseal_base|chatterbox|P4a+A\endcsname{0}
\expandafter\def\csname cvn@ext1.ext1|neg_accept_default|audioseal_base|chatterbox|P4a+A\endcsname{0}
\expandafter\def\csname cvd@ext1.ext1|neg_accept_default|audioseal_base|chatterbox|P4a+A\endcsname{300}
\expandafter\def\csname cv@ext1.ext1|neg_accept_default|audioseal_base|chatterbox|clean\endcsname{0}
\expandafter\def\csname cvn@ext1.ext1|neg_accept_default|audioseal_base|chatterbox|clean\endcsname{0}
\expandafter\def\csname cvd@ext1.ext1|neg_accept_default|audioseal_base|chatterbox|clean\endcsname{300}
\expandafter\def\csname cv@ext1.ext1|neg_accept_default|audioseal_base|cosyvoice2|C0\endcsname{0}
\expandafter\def\csname cvn@ext1.ext1|neg_accept_default|audioseal_base|cosyvoice2|C0\endcsname{0}
\expandafter\def\csname cvd@ext1.ext1|neg_accept_default|audioseal_base|cosyvoice2|C0\endcsname{300}
\expandafter\def\csname cv@ext1.ext1|neg_accept_default|audioseal_base|cosyvoice2|C1b\endcsname{0}
\expandafter\def\csname cvn@ext1.ext1|neg_accept_default|audioseal_base|cosyvoice2|C1b\endcsname{0}
\expandafter\def\csname cvd@ext1.ext1|neg_accept_default|audioseal_base|cosyvoice2|C1b\endcsname{300}
\expandafter\def\csname cv@ext1.ext1|neg_accept_default|audioseal_base|cosyvoice2|P1\endcsname{0}
\expandafter\def\csname cvn@ext1.ext1|neg_accept_default|audioseal_base|cosyvoice2|P1\endcsname{0}
\expandafter\def\csname cvd@ext1.ext1|neg_accept_default|audioseal_base|cosyvoice2|P1\endcsname{300}
\expandafter\def\csname cv@ext1.ext1|neg_accept_default|audioseal_base|cosyvoice2|P1+A\endcsname{0}
\expandafter\def\csname cvn@ext1.ext1|neg_accept_default|audioseal_base|cosyvoice2|P1+A\endcsname{0}
\expandafter\def\csname cvd@ext1.ext1|neg_accept_default|audioseal_base|cosyvoice2|P1+A\endcsname{300}
\expandafter\def\csname cv@ext1.ext1|neg_accept_default|audioseal_base|cosyvoice2|P2\endcsname{0}
\expandafter\def\csname cvn@ext1.ext1|neg_accept_default|audioseal_base|cosyvoice2|P2\endcsname{0}
\expandafter\def\csname cvd@ext1.ext1|neg_accept_default|audioseal_base|cosyvoice2|P2\endcsname{300}
\expandafter\def\csname cv@ext1.ext1|neg_accept_default|audioseal_base|cosyvoice2|P2+A\endcsname{0}
\expandafter\def\csname cvn@ext1.ext1|neg_accept_default|audioseal_base|cosyvoice2|P2+A\endcsname{0}
\expandafter\def\csname cvd@ext1.ext1|neg_accept_default|audioseal_base|cosyvoice2|P2+A\endcsname{300}
\expandafter\def\csname cv@ext1.ext1|neg_accept_default|audioseal_base|cosyvoice2|P3\endcsname{0}
\expandafter\def\csname cvn@ext1.ext1|neg_accept_default|audioseal_base|cosyvoice2|P3\endcsname{0}
\expandafter\def\csname cvd@ext1.ext1|neg_accept_default|audioseal_base|cosyvoice2|P3\endcsname{300}
\expandafter\def\csname cv@ext1.ext1|neg_accept_default|audioseal_base|cosyvoice2|P3+A\endcsname{0}
\expandafter\def\csname cvn@ext1.ext1|neg_accept_default|audioseal_base|cosyvoice2|P3+A\endcsname{0}
\expandafter\def\csname cvd@ext1.ext1|neg_accept_default|audioseal_base|cosyvoice2|P3+A\endcsname{300}
\expandafter\def\csname cv@ext1.ext1|neg_accept_default|audioseal_base|cosyvoice2|P4a\endcsname{0}
\expandafter\def\csname cvn@ext1.ext1|neg_accept_default|audioseal_base|cosyvoice2|P4a\endcsname{0}
\expandafter\def\csname cvd@ext1.ext1|neg_accept_default|audioseal_base|cosyvoice2|P4a\endcsname{300}
\expandafter\def\csname cv@ext1.ext1|neg_accept_default|audioseal_base|cosyvoice2|P4a+A\endcsname{0}
\expandafter\def\csname cvn@ext1.ext1|neg_accept_default|audioseal_base|cosyvoice2|P4a+A\endcsname{0}
\expandafter\def\csname cvd@ext1.ext1|neg_accept_default|audioseal_base|cosyvoice2|P4a+A\endcsname{300}
\expandafter\def\csname cv@ext1.ext1|neg_accept_default|audioseal_base|cosyvoice2|clean\endcsname{0}
\expandafter\def\csname cvn@ext1.ext1|neg_accept_default|audioseal_base|cosyvoice2|clean\endcsname{0}
\expandafter\def\csname cvd@ext1.ext1|neg_accept_default|audioseal_base|cosyvoice2|clean\endcsname{300}
\expandafter\def\csname cv@ext1.ext1|neg_accept_default|audioseal_base|f5tts|C0\endcsname{0}
\expandafter\def\csname cvn@ext1.ext1|neg_accept_default|audioseal_base|f5tts|C0\endcsname{0}
\expandafter\def\csname cvd@ext1.ext1|neg_accept_default|audioseal_base|f5tts|C0\endcsname{298}
\expandafter\def\csname cv@ext1.ext1|neg_accept_default|audioseal_base|f5tts|C1b\endcsname{0}
\expandafter\def\csname cvn@ext1.ext1|neg_accept_default|audioseal_base|f5tts|C1b\endcsname{0}
\expandafter\def\csname cvd@ext1.ext1|neg_accept_default|audioseal_base|f5tts|C1b\endcsname{298}
\expandafter\def\csname cv@ext1.ext1|neg_accept_default|audioseal_base|f5tts|P1\endcsname{0}
\expandafter\def\csname cvn@ext1.ext1|neg_accept_default|audioseal_base|f5tts|P1\endcsname{0}
\expandafter\def\csname cvd@ext1.ext1|neg_accept_default|audioseal_base|f5tts|P1\endcsname{298}
\expandafter\def\csname cv@ext1.ext1|neg_accept_default|audioseal_base|f5tts|P1+A\endcsname{0}
\expandafter\def\csname cvn@ext1.ext1|neg_accept_default|audioseal_base|f5tts|P1+A\endcsname{0}
\expandafter\def\csname cvd@ext1.ext1|neg_accept_default|audioseal_base|f5tts|P1+A\endcsname{298}
\expandafter\def\csname cv@ext1.ext1|neg_accept_default|audioseal_base|f5tts|P2\endcsname{0}
\expandafter\def\csname cvn@ext1.ext1|neg_accept_default|audioseal_base|f5tts|P2\endcsname{0}
\expandafter\def\csname cvd@ext1.ext1|neg_accept_default|audioseal_base|f5tts|P2\endcsname{298}
\expandafter\def\csname cv@ext1.ext1|neg_accept_default|audioseal_base|f5tts|P2+A\endcsname{0}
\expandafter\def\csname cvn@ext1.ext1|neg_accept_default|audioseal_base|f5tts|P2+A\endcsname{0}
\expandafter\def\csname cvd@ext1.ext1|neg_accept_default|audioseal_base|f5tts|P2+A\endcsname{298}
\expandafter\def\csname cv@ext1.ext1|neg_accept_default|audioseal_base|f5tts|P3\endcsname{0}
\expandafter\def\csname cvn@ext1.ext1|neg_accept_default|audioseal_base|f5tts|P3\endcsname{0}
\expandafter\def\csname cvd@ext1.ext1|neg_accept_default|audioseal_base|f5tts|P3\endcsname{298}
\expandafter\def\csname cv@ext1.ext1|neg_accept_default|audioseal_base|f5tts|P3+A\endcsname{0}
\expandafter\def\csname cvn@ext1.ext1|neg_accept_default|audioseal_base|f5tts|P3+A\endcsname{0}
\expandafter\def\csname cvd@ext1.ext1|neg_accept_default|audioseal_base|f5tts|P3+A\endcsname{298}
\expandafter\def\csname cv@ext1.ext1|neg_accept_default|audioseal_base|f5tts|P4a\endcsname{0}
\expandafter\def\csname cvn@ext1.ext1|neg_accept_default|audioseal_base|f5tts|P4a\endcsname{0}
\expandafter\def\csname cvd@ext1.ext1|neg_accept_default|audioseal_base|f5tts|P4a\endcsname{298}
\expandafter\def\csname cv@ext1.ext1|neg_accept_default|audioseal_base|f5tts|P4a+A\endcsname{0}
\expandafter\def\csname cvn@ext1.ext1|neg_accept_default|audioseal_base|f5tts|P4a+A\endcsname{0}
\expandafter\def\csname cvd@ext1.ext1|neg_accept_default|audioseal_base|f5tts|P4a+A\endcsname{298}
\expandafter\def\csname cv@ext1.ext1|neg_accept_default|audioseal_base|f5tts|clean\endcsname{0}
\expandafter\def\csname cvn@ext1.ext1|neg_accept_default|audioseal_base|f5tts|clean\endcsname{0}
\expandafter\def\csname cvd@ext1.ext1|neg_accept_default|audioseal_base|f5tts|clean\endcsname{298}
\expandafter\def\csname cv@ext1.ext1|neg_accept_default|audioseal_streaming|chatterbox|C0\endcsname{0}
\expandafter\def\csname cvn@ext1.ext1|neg_accept_default|audioseal_streaming|chatterbox|C0\endcsname{0}
\expandafter\def\csname cvd@ext1.ext1|neg_accept_default|audioseal_streaming|chatterbox|C0\endcsname{300}
\expandafter\def\csname cv@ext1.ext1|neg_accept_default|audioseal_streaming|chatterbox|C1b\endcsname{0}
\expandafter\def\csname cvn@ext1.ext1|neg_accept_default|audioseal_streaming|chatterbox|C1b\endcsname{0}
\expandafter\def\csname cvd@ext1.ext1|neg_accept_default|audioseal_streaming|chatterbox|C1b\endcsname{300}
\expandafter\def\csname cv@ext1.ext1|neg_accept_default|audioseal_streaming|chatterbox|P1\endcsname{0}
\expandafter\def\csname cvn@ext1.ext1|neg_accept_default|audioseal_streaming|chatterbox|P1\endcsname{0}
\expandafter\def\csname cvd@ext1.ext1|neg_accept_default|audioseal_streaming|chatterbox|P1\endcsname{300}
\expandafter\def\csname cv@ext1.ext1|neg_accept_default|audioseal_streaming|chatterbox|P1+A\endcsname{0}
\expandafter\def\csname cvn@ext1.ext1|neg_accept_default|audioseal_streaming|chatterbox|P1+A\endcsname{0}
\expandafter\def\csname cvd@ext1.ext1|neg_accept_default|audioseal_streaming|chatterbox|P1+A\endcsname{300}
\expandafter\def\csname cv@ext1.ext1|neg_accept_default|audioseal_streaming|chatterbox|P2\endcsname{0}
\expandafter\def\csname cvn@ext1.ext1|neg_accept_default|audioseal_streaming|chatterbox|P2\endcsname{0}
\expandafter\def\csname cvd@ext1.ext1|neg_accept_default|audioseal_streaming|chatterbox|P2\endcsname{300}
\expandafter\def\csname cv@ext1.ext1|neg_accept_default|audioseal_streaming|chatterbox|P2+A\endcsname{0}
\expandafter\def\csname cvn@ext1.ext1|neg_accept_default|audioseal_streaming|chatterbox|P2+A\endcsname{0}
\expandafter\def\csname cvd@ext1.ext1|neg_accept_default|audioseal_streaming|chatterbox|P2+A\endcsname{300}
\expandafter\def\csname cv@ext1.ext1|neg_accept_default|audioseal_streaming|chatterbox|P3\endcsname{0}
\expandafter\def\csname cvn@ext1.ext1|neg_accept_default|audioseal_streaming|chatterbox|P3\endcsname{0}
\expandafter\def\csname cvd@ext1.ext1|neg_accept_default|audioseal_streaming|chatterbox|P3\endcsname{300}
\expandafter\def\csname cv@ext1.ext1|neg_accept_default|audioseal_streaming|chatterbox|P3+A\endcsname{0}
\expandafter\def\csname cvn@ext1.ext1|neg_accept_default|audioseal_streaming|chatterbox|P3+A\endcsname{0}
\expandafter\def\csname cvd@ext1.ext1|neg_accept_default|audioseal_streaming|chatterbox|P3+A\endcsname{300}
\expandafter\def\csname cv@ext1.ext1|neg_accept_default|audioseal_streaming|chatterbox|P4a\endcsname{0}
\expandafter\def\csname cvn@ext1.ext1|neg_accept_default|audioseal_streaming|chatterbox|P4a\endcsname{0}
\expandafter\def\csname cvd@ext1.ext1|neg_accept_default|audioseal_streaming|chatterbox|P4a\endcsname{300}
\expandafter\def\csname cv@ext1.ext1|neg_accept_default|audioseal_streaming|chatterbox|P4a+A\endcsname{0}
\expandafter\def\csname cvn@ext1.ext1|neg_accept_default|audioseal_streaming|chatterbox|P4a+A\endcsname{0}
\expandafter\def\csname cvd@ext1.ext1|neg_accept_default|audioseal_streaming|chatterbox|P4a+A\endcsname{300}
\expandafter\def\csname cv@ext1.ext1|neg_accept_default|audioseal_streaming|chatterbox|clean\endcsname{0}
\expandafter\def\csname cvn@ext1.ext1|neg_accept_default|audioseal_streaming|chatterbox|clean\endcsname{0}
\expandafter\def\csname cvd@ext1.ext1|neg_accept_default|audioseal_streaming|chatterbox|clean\endcsname{300}
\expandafter\def\csname cv@ext1.ext1|neg_accept_default|audioseal_streaming|cosyvoice2|C0\endcsname{0}
\expandafter\def\csname cvn@ext1.ext1|neg_accept_default|audioseal_streaming|cosyvoice2|C0\endcsname{0}
\expandafter\def\csname cvd@ext1.ext1|neg_accept_default|audioseal_streaming|cosyvoice2|C0\endcsname{300}
\expandafter\def\csname cv@ext1.ext1|neg_accept_default|audioseal_streaming|cosyvoice2|C1b\endcsname{0}
\expandafter\def\csname cvn@ext1.ext1|neg_accept_default|audioseal_streaming|cosyvoice2|C1b\endcsname{0}
\expandafter\def\csname cvd@ext1.ext1|neg_accept_default|audioseal_streaming|cosyvoice2|C1b\endcsname{300}
\expandafter\def\csname cv@ext1.ext1|neg_accept_default|audioseal_streaming|cosyvoice2|P1\endcsname{0}
\expandafter\def\csname cvn@ext1.ext1|neg_accept_default|audioseal_streaming|cosyvoice2|P1\endcsname{0}
\expandafter\def\csname cvd@ext1.ext1|neg_accept_default|audioseal_streaming|cosyvoice2|P1\endcsname{300}
\expandafter\def\csname cv@ext1.ext1|neg_accept_default|audioseal_streaming|cosyvoice2|P1+A\endcsname{0}
\expandafter\def\csname cvn@ext1.ext1|neg_accept_default|audioseal_streaming|cosyvoice2|P1+A\endcsname{0}
\expandafter\def\csname cvd@ext1.ext1|neg_accept_default|audioseal_streaming|cosyvoice2|P1+A\endcsname{300}
\expandafter\def\csname cv@ext1.ext1|neg_accept_default|audioseal_streaming|cosyvoice2|P2\endcsname{0}
\expandafter\def\csname cvn@ext1.ext1|neg_accept_default|audioseal_streaming|cosyvoice2|P2\endcsname{0}
\expandafter\def\csname cvd@ext1.ext1|neg_accept_default|audioseal_streaming|cosyvoice2|P2\endcsname{300}
\expandafter\def\csname cv@ext1.ext1|neg_accept_default|audioseal_streaming|cosyvoice2|P2+A\endcsname{0}
\expandafter\def\csname cvn@ext1.ext1|neg_accept_default|audioseal_streaming|cosyvoice2|P2+A\endcsname{0}
\expandafter\def\csname cvd@ext1.ext1|neg_accept_default|audioseal_streaming|cosyvoice2|P2+A\endcsname{300}
\expandafter\def\csname cv@ext1.ext1|neg_accept_default|audioseal_streaming|cosyvoice2|P3\endcsname{0}
\expandafter\def\csname cvn@ext1.ext1|neg_accept_default|audioseal_streaming|cosyvoice2|P3\endcsname{0}
\expandafter\def\csname cvd@ext1.ext1|neg_accept_default|audioseal_streaming|cosyvoice2|P3\endcsname{300}
\expandafter\def\csname cv@ext1.ext1|neg_accept_default|audioseal_streaming|cosyvoice2|P3+A\endcsname{0}
\expandafter\def\csname cvn@ext1.ext1|neg_accept_default|audioseal_streaming|cosyvoice2|P3+A\endcsname{0}
\expandafter\def\csname cvd@ext1.ext1|neg_accept_default|audioseal_streaming|cosyvoice2|P3+A\endcsname{300}
\expandafter\def\csname cv@ext1.ext1|neg_accept_default|audioseal_streaming|cosyvoice2|P4a\endcsname{0}
\expandafter\def\csname cvn@ext1.ext1|neg_accept_default|audioseal_streaming|cosyvoice2|P4a\endcsname{0}
\expandafter\def\csname cvd@ext1.ext1|neg_accept_default|audioseal_streaming|cosyvoice2|P4a\endcsname{300}
\expandafter\def\csname cv@ext1.ext1|neg_accept_default|audioseal_streaming|cosyvoice2|P4a+A\endcsname{0}
\expandafter\def\csname cvn@ext1.ext1|neg_accept_default|audioseal_streaming|cosyvoice2|P4a+A\endcsname{0}
\expandafter\def\csname cvd@ext1.ext1|neg_accept_default|audioseal_streaming|cosyvoice2|P4a+A\endcsname{300}
\expandafter\def\csname cv@ext1.ext1|neg_accept_default|audioseal_streaming|cosyvoice2|clean\endcsname{0}
\expandafter\def\csname cvn@ext1.ext1|neg_accept_default|audioseal_streaming|cosyvoice2|clean\endcsname{0}
\expandafter\def\csname cvd@ext1.ext1|neg_accept_default|audioseal_streaming|cosyvoice2|clean\endcsname{300}
\expandafter\def\csname cv@ext1.ext1|neg_accept_default|audioseal_streaming|f5tts|C0\endcsname{0}
\expandafter\def\csname cvn@ext1.ext1|neg_accept_default|audioseal_streaming|f5tts|C0\endcsname{0}
\expandafter\def\csname cvd@ext1.ext1|neg_accept_default|audioseal_streaming|f5tts|C0\endcsname{298}
\expandafter\def\csname cv@ext1.ext1|neg_accept_default|audioseal_streaming|f5tts|C1b\endcsname{0.0034}
\expandafter\def\csname cvn@ext1.ext1|neg_accept_default|audioseal_streaming|f5tts|C1b\endcsname{1}
\expandafter\def\csname cvd@ext1.ext1|neg_accept_default|audioseal_streaming|f5tts|C1b\endcsname{298}
\expandafter\def\csname cv@ext1.ext1|neg_accept_default|audioseal_streaming|f5tts|P1\endcsname{0}
\expandafter\def\csname cvn@ext1.ext1|neg_accept_default|audioseal_streaming|f5tts|P1\endcsname{0}
\expandafter\def\csname cvd@ext1.ext1|neg_accept_default|audioseal_streaming|f5tts|P1\endcsname{298}
\expandafter\def\csname cv@ext1.ext1|neg_accept_default|audioseal_streaming|f5tts|P1+A\endcsname{0}
\expandafter\def\csname cvn@ext1.ext1|neg_accept_default|audioseal_streaming|f5tts|P1+A\endcsname{0}
\expandafter\def\csname cvd@ext1.ext1|neg_accept_default|audioseal_streaming|f5tts|P1+A\endcsname{298}
\expandafter\def\csname cv@ext1.ext1|neg_accept_default|audioseal_streaming|f5tts|P2\endcsname{0}
\expandafter\def\csname cvn@ext1.ext1|neg_accept_default|audioseal_streaming|f5tts|P2\endcsname{0}
\expandafter\def\csname cvd@ext1.ext1|neg_accept_default|audioseal_streaming|f5tts|P2\endcsname{298}
\expandafter\def\csname cv@ext1.ext1|neg_accept_default|audioseal_streaming|f5tts|P2+A\endcsname{0}
\expandafter\def\csname cvn@ext1.ext1|neg_accept_default|audioseal_streaming|f5tts|P2+A\endcsname{0}
\expandafter\def\csname cvd@ext1.ext1|neg_accept_default|audioseal_streaming|f5tts|P2+A\endcsname{298}
\expandafter\def\csname cv@ext1.ext1|neg_accept_default|audioseal_streaming|f5tts|P3\endcsname{0}
\expandafter\def\csname cvn@ext1.ext1|neg_accept_default|audioseal_streaming|f5tts|P3\endcsname{0}
\expandafter\def\csname cvd@ext1.ext1|neg_accept_default|audioseal_streaming|f5tts|P3\endcsname{298}
\expandafter\def\csname cv@ext1.ext1|neg_accept_default|audioseal_streaming|f5tts|P3+A\endcsname{0}
\expandafter\def\csname cvn@ext1.ext1|neg_accept_default|audioseal_streaming|f5tts|P3+A\endcsname{0}
\expandafter\def\csname cvd@ext1.ext1|neg_accept_default|audioseal_streaming|f5tts|P3+A\endcsname{298}
\expandafter\def\csname cv@ext1.ext1|neg_accept_default|audioseal_streaming|f5tts|P4a\endcsname{0}
\expandafter\def\csname cvn@ext1.ext1|neg_accept_default|audioseal_streaming|f5tts|P4a\endcsname{0}
\expandafter\def\csname cvd@ext1.ext1|neg_accept_default|audioseal_streaming|f5tts|P4a\endcsname{298}
\expandafter\def\csname cv@ext1.ext1|neg_accept_default|audioseal_streaming|f5tts|P4a+A\endcsname{0}
\expandafter\def\csname cvn@ext1.ext1|neg_accept_default|audioseal_streaming|f5tts|P4a+A\endcsname{0}
\expandafter\def\csname cvd@ext1.ext1|neg_accept_default|audioseal_streaming|f5tts|P4a+A\endcsname{298}
\expandafter\def\csname cv@ext1.ext1|neg_accept_default|audioseal_streaming|f5tts|clean\endcsname{0}
\expandafter\def\csname cvn@ext1.ext1|neg_accept_default|audioseal_streaming|f5tts|clean\endcsname{0}
\expandafter\def\csname cvd@ext1.ext1|neg_accept_default|audioseal_streaming|f5tts|clean\endcsname{298}
\expandafter\def\csname cv@ext1.ext1|neg_accept_default|aware|chatterbox|C0\endcsname{0}
\expandafter\def\csname cvn@ext1.ext1|neg_accept_default|aware|chatterbox|C0\endcsname{0}
\expandafter\def\csname cvd@ext1.ext1|neg_accept_default|aware|chatterbox|C0\endcsname{300}
\expandafter\def\csname cv@ext1.ext1|neg_accept_default|aware|chatterbox|C1b\endcsname{0}
\expandafter\def\csname cvn@ext1.ext1|neg_accept_default|aware|chatterbox|C1b\endcsname{0}
\expandafter\def\csname cvd@ext1.ext1|neg_accept_default|aware|chatterbox|C1b\endcsname{300}
\expandafter\def\csname cv@ext1.ext1|neg_accept_default|aware|chatterbox|P1\endcsname{0}
\expandafter\def\csname cvn@ext1.ext1|neg_accept_default|aware|chatterbox|P1\endcsname{0}
\expandafter\def\csname cvd@ext1.ext1|neg_accept_default|aware|chatterbox|P1\endcsname{300}
\expandafter\def\csname cv@ext1.ext1|neg_accept_default|aware|chatterbox|P1+A\endcsname{0}
\expandafter\def\csname cvn@ext1.ext1|neg_accept_default|aware|chatterbox|P1+A\endcsname{0}
\expandafter\def\csname cvd@ext1.ext1|neg_accept_default|aware|chatterbox|P1+A\endcsname{300}
\expandafter\def\csname cv@ext1.ext1|neg_accept_default|aware|chatterbox|P2\endcsname{0.0033}
\expandafter\def\csname cvn@ext1.ext1|neg_accept_default|aware|chatterbox|P2\endcsname{1}
\expandafter\def\csname cvd@ext1.ext1|neg_accept_default|aware|chatterbox|P2\endcsname{300}
\expandafter\def\csname cv@ext1.ext1|neg_accept_default|aware|chatterbox|P2+A\endcsname{0}
\expandafter\def\csname cvn@ext1.ext1|neg_accept_default|aware|chatterbox|P2+A\endcsname{0}
\expandafter\def\csname cvd@ext1.ext1|neg_accept_default|aware|chatterbox|P2+A\endcsname{300}
\expandafter\def\csname cv@ext1.ext1|neg_accept_default|aware|chatterbox|P3\endcsname{0}
\expandafter\def\csname cvn@ext1.ext1|neg_accept_default|aware|chatterbox|P3\endcsname{0}
\expandafter\def\csname cvd@ext1.ext1|neg_accept_default|aware|chatterbox|P3\endcsname{300}
\expandafter\def\csname cv@ext1.ext1|neg_accept_default|aware|chatterbox|P3+A\endcsname{0}
\expandafter\def\csname cvn@ext1.ext1|neg_accept_default|aware|chatterbox|P3+A\endcsname{0}
\expandafter\def\csname cvd@ext1.ext1|neg_accept_default|aware|chatterbox|P3+A\endcsname{300}
\expandafter\def\csname cv@ext1.ext1|neg_accept_default|aware|chatterbox|P4a\endcsname{0.0033}
\expandafter\def\csname cvn@ext1.ext1|neg_accept_default|aware|chatterbox|P4a\endcsname{1}
\expandafter\def\csname cvd@ext1.ext1|neg_accept_default|aware|chatterbox|P4a\endcsname{300}
\expandafter\def\csname cv@ext1.ext1|neg_accept_default|aware|chatterbox|P4a+A\endcsname{0}
\expandafter\def\csname cvn@ext1.ext1|neg_accept_default|aware|chatterbox|P4a+A\endcsname{0}
\expandafter\def\csname cvd@ext1.ext1|neg_accept_default|aware|chatterbox|P4a+A\endcsname{300}
\expandafter\def\csname cv@ext1.ext1|neg_accept_default|aware|chatterbox|clean\endcsname{0}
\expandafter\def\csname cvn@ext1.ext1|neg_accept_default|aware|chatterbox|clean\endcsname{0}
\expandafter\def\csname cvd@ext1.ext1|neg_accept_default|aware|chatterbox|clean\endcsname{300}
\expandafter\def\csname cv@ext1.ext1|neg_accept_default|aware|cosyvoice2|C0\endcsname{0}
\expandafter\def\csname cvn@ext1.ext1|neg_accept_default|aware|cosyvoice2|C0\endcsname{0}
\expandafter\def\csname cvd@ext1.ext1|neg_accept_default|aware|cosyvoice2|C0\endcsname{300}
\expandafter\def\csname cv@ext1.ext1|neg_accept_default|aware|cosyvoice2|C1b\endcsname{0}
\expandafter\def\csname cvn@ext1.ext1|neg_accept_default|aware|cosyvoice2|C1b\endcsname{0}
\expandafter\def\csname cvd@ext1.ext1|neg_accept_default|aware|cosyvoice2|C1b\endcsname{300}
\expandafter\def\csname cv@ext1.ext1|neg_accept_default|aware|cosyvoice2|P1\endcsname{0.0033}
\expandafter\def\csname cvn@ext1.ext1|neg_accept_default|aware|cosyvoice2|P1\endcsname{1}
\expandafter\def\csname cvd@ext1.ext1|neg_accept_default|aware|cosyvoice2|P1\endcsname{300}
\expandafter\def\csname cv@ext1.ext1|neg_accept_default|aware|cosyvoice2|P1+A\endcsname{0}
\expandafter\def\csname cvn@ext1.ext1|neg_accept_default|aware|cosyvoice2|P1+A\endcsname{0}
\expandafter\def\csname cvd@ext1.ext1|neg_accept_default|aware|cosyvoice2|P1+A\endcsname{300}
\expandafter\def\csname cv@ext1.ext1|neg_accept_default|aware|cosyvoice2|P2\endcsname{0}
\expandafter\def\csname cvn@ext1.ext1|neg_accept_default|aware|cosyvoice2|P2\endcsname{0}
\expandafter\def\csname cvd@ext1.ext1|neg_accept_default|aware|cosyvoice2|P2\endcsname{300}
\expandafter\def\csname cv@ext1.ext1|neg_accept_default|aware|cosyvoice2|P2+A\endcsname{0}
\expandafter\def\csname cvn@ext1.ext1|neg_accept_default|aware|cosyvoice2|P2+A\endcsname{0}
\expandafter\def\csname cvd@ext1.ext1|neg_accept_default|aware|cosyvoice2|P2+A\endcsname{300}
\expandafter\def\csname cv@ext1.ext1|neg_accept_default|aware|cosyvoice2|P3\endcsname{0}
\expandafter\def\csname cvn@ext1.ext1|neg_accept_default|aware|cosyvoice2|P3\endcsname{0}
\expandafter\def\csname cvd@ext1.ext1|neg_accept_default|aware|cosyvoice2|P3\endcsname{300}
\expandafter\def\csname cv@ext1.ext1|neg_accept_default|aware|cosyvoice2|P3+A\endcsname{0.0033}
\expandafter\def\csname cvn@ext1.ext1|neg_accept_default|aware|cosyvoice2|P3+A\endcsname{1}
\expandafter\def\csname cvd@ext1.ext1|neg_accept_default|aware|cosyvoice2|P3+A\endcsname{300}
\expandafter\def\csname cv@ext1.ext1|neg_accept_default|aware|cosyvoice2|P4a\endcsname{0}
\expandafter\def\csname cvn@ext1.ext1|neg_accept_default|aware|cosyvoice2|P4a\endcsname{0}
\expandafter\def\csname cvd@ext1.ext1|neg_accept_default|aware|cosyvoice2|P4a\endcsname{300}
\expandafter\def\csname cv@ext1.ext1|neg_accept_default|aware|cosyvoice2|P4a+A\endcsname{0.0033}
\expandafter\def\csname cvn@ext1.ext1|neg_accept_default|aware|cosyvoice2|P4a+A\endcsname{1}
\expandafter\def\csname cvd@ext1.ext1|neg_accept_default|aware|cosyvoice2|P4a+A\endcsname{300}
\expandafter\def\csname cv@ext1.ext1|neg_accept_default|aware|cosyvoice2|clean\endcsname{0}
\expandafter\def\csname cvn@ext1.ext1|neg_accept_default|aware|cosyvoice2|clean\endcsname{0}
\expandafter\def\csname cvd@ext1.ext1|neg_accept_default|aware|cosyvoice2|clean\endcsname{300}
\expandafter\def\csname cv@ext1.ext1|neg_accept_default|aware|f5tts|C0\endcsname{0}
\expandafter\def\csname cvn@ext1.ext1|neg_accept_default|aware|f5tts|C0\endcsname{0}
\expandafter\def\csname cvd@ext1.ext1|neg_accept_default|aware|f5tts|C0\endcsname{298}
\expandafter\def\csname cv@ext1.ext1|neg_accept_default|aware|f5tts|C1b\endcsname{0.0034}
\expandafter\def\csname cvn@ext1.ext1|neg_accept_default|aware|f5tts|C1b\endcsname{1}
\expandafter\def\csname cvd@ext1.ext1|neg_accept_default|aware|f5tts|C1b\endcsname{298}
\expandafter\def\csname cv@ext1.ext1|neg_accept_default|aware|f5tts|P1\endcsname{0}
\expandafter\def\csname cvn@ext1.ext1|neg_accept_default|aware|f5tts|P1\endcsname{0}
\expandafter\def\csname cvd@ext1.ext1|neg_accept_default|aware|f5tts|P1\endcsname{298}
\expandafter\def\csname cv@ext1.ext1|neg_accept_default|aware|f5tts|P1+A\endcsname{0.0067}
\expandafter\def\csname cvn@ext1.ext1|neg_accept_default|aware|f5tts|P1+A\endcsname{2}
\expandafter\def\csname cvd@ext1.ext1|neg_accept_default|aware|f5tts|P1+A\endcsname{298}
\expandafter\def\csname cv@ext1.ext1|neg_accept_default|aware|f5tts|P2\endcsname{0.0101}
\expandafter\def\csname cvn@ext1.ext1|neg_accept_default|aware|f5tts|P2\endcsname{3}
\expandafter\def\csname cvd@ext1.ext1|neg_accept_default|aware|f5tts|P2\endcsname{298}
\expandafter\def\csname cv@ext1.ext1|neg_accept_default|aware|f5tts|P2+A\endcsname{0}
\expandafter\def\csname cvn@ext1.ext1|neg_accept_default|aware|f5tts|P2+A\endcsname{0}
\expandafter\def\csname cvd@ext1.ext1|neg_accept_default|aware|f5tts|P2+A\endcsname{298}
\expandafter\def\csname cv@ext1.ext1|neg_accept_default|aware|f5tts|P3\endcsname{0.0034}
\expandafter\def\csname cvn@ext1.ext1|neg_accept_default|aware|f5tts|P3\endcsname{1}
\expandafter\def\csname cvd@ext1.ext1|neg_accept_default|aware|f5tts|P3\endcsname{298}
\expandafter\def\csname cv@ext1.ext1|neg_accept_default|aware|f5tts|P3+A\endcsname{0.0034}
\expandafter\def\csname cvn@ext1.ext1|neg_accept_default|aware|f5tts|P3+A\endcsname{1}
\expandafter\def\csname cvd@ext1.ext1|neg_accept_default|aware|f5tts|P3+A\endcsname{298}
\expandafter\def\csname cv@ext1.ext1|neg_accept_default|aware|f5tts|P4a\endcsname{0.0034}
\expandafter\def\csname cvn@ext1.ext1|neg_accept_default|aware|f5tts|P4a\endcsname{1}
\expandafter\def\csname cvd@ext1.ext1|neg_accept_default|aware|f5tts|P4a\endcsname{298}
\expandafter\def\csname cv@ext1.ext1|neg_accept_default|aware|f5tts|P4a+A\endcsname{0.0034}
\expandafter\def\csname cvn@ext1.ext1|neg_accept_default|aware|f5tts|P4a+A\endcsname{1}
\expandafter\def\csname cvd@ext1.ext1|neg_accept_default|aware|f5tts|P4a+A\endcsname{298}
\expandafter\def\csname cv@ext1.ext1|neg_accept_default|aware|f5tts|clean\endcsname{0}
\expandafter\def\csname cvn@ext1.ext1|neg_accept_default|aware|f5tts|clean\endcsname{0}
\expandafter\def\csname cvd@ext1.ext1|neg_accept_default|aware|f5tts|clean\endcsname{298}
\expandafter\def\csname cv@ext1.ext1|neg_accept_default|craw|chatterbox|C0\endcsname{0}
\expandafter\def\csname cvn@ext1.ext1|neg_accept_default|craw|chatterbox|C0\endcsname{0}
\expandafter\def\csname cvd@ext1.ext1|neg_accept_default|craw|chatterbox|C0\endcsname{300}
\expandafter\def\csname cv@ext1.ext1|neg_accept_default|craw|chatterbox|C1b\endcsname{0}
\expandafter\def\csname cvn@ext1.ext1|neg_accept_default|craw|chatterbox|C1b\endcsname{0}
\expandafter\def\csname cvd@ext1.ext1|neg_accept_default|craw|chatterbox|C1b\endcsname{300}
\expandafter\def\csname cv@ext1.ext1|neg_accept_default|craw|chatterbox|P1\endcsname{0}
\expandafter\def\csname cvn@ext1.ext1|neg_accept_default|craw|chatterbox|P1\endcsname{0}
\expandafter\def\csname cvd@ext1.ext1|neg_accept_default|craw|chatterbox|P1\endcsname{300}
\expandafter\def\csname cv@ext1.ext1|neg_accept_default|craw|chatterbox|P1+A\endcsname{0}
\expandafter\def\csname cvn@ext1.ext1|neg_accept_default|craw|chatterbox|P1+A\endcsname{0}
\expandafter\def\csname cvd@ext1.ext1|neg_accept_default|craw|chatterbox|P1+A\endcsname{300}
\expandafter\def\csname cv@ext1.ext1|neg_accept_default|craw|chatterbox|P2\endcsname{0}
\expandafter\def\csname cvn@ext1.ext1|neg_accept_default|craw|chatterbox|P2\endcsname{0}
\expandafter\def\csname cvd@ext1.ext1|neg_accept_default|craw|chatterbox|P2\endcsname{300}
\expandafter\def\csname cv@ext1.ext1|neg_accept_default|craw|chatterbox|P2+A\endcsname{0.0033}
\expandafter\def\csname cvn@ext1.ext1|neg_accept_default|craw|chatterbox|P2+A\endcsname{1}
\expandafter\def\csname cvd@ext1.ext1|neg_accept_default|craw|chatterbox|P2+A\endcsname{300}
\expandafter\def\csname cv@ext1.ext1|neg_accept_default|craw|chatterbox|P3\endcsname{0}
\expandafter\def\csname cvn@ext1.ext1|neg_accept_default|craw|chatterbox|P3\endcsname{0}
\expandafter\def\csname cvd@ext1.ext1|neg_accept_default|craw|chatterbox|P3\endcsname{300}
\expandafter\def\csname cv@ext1.ext1|neg_accept_default|craw|chatterbox|P3+A\endcsname{0}
\expandafter\def\csname cvn@ext1.ext1|neg_accept_default|craw|chatterbox|P3+A\endcsname{0}
\expandafter\def\csname cvd@ext1.ext1|neg_accept_default|craw|chatterbox|P3+A\endcsname{300}
\expandafter\def\csname cv@ext1.ext1|neg_accept_default|craw|chatterbox|P4a\endcsname{0}
\expandafter\def\csname cvn@ext1.ext1|neg_accept_default|craw|chatterbox|P4a\endcsname{0}
\expandafter\def\csname cvd@ext1.ext1|neg_accept_default|craw|chatterbox|P4a\endcsname{300}
\expandafter\def\csname cv@ext1.ext1|neg_accept_default|craw|chatterbox|P4a+A\endcsname{0}
\expandafter\def\csname cvn@ext1.ext1|neg_accept_default|craw|chatterbox|P4a+A\endcsname{0}
\expandafter\def\csname cvd@ext1.ext1|neg_accept_default|craw|chatterbox|P4a+A\endcsname{300}
\expandafter\def\csname cv@ext1.ext1|neg_accept_default|craw|chatterbox|clean\endcsname{0}
\expandafter\def\csname cvn@ext1.ext1|neg_accept_default|craw|chatterbox|clean\endcsname{0}
\expandafter\def\csname cvd@ext1.ext1|neg_accept_default|craw|chatterbox|clean\endcsname{300}
\expandafter\def\csname cv@ext1.ext1|neg_accept_default|craw|cosyvoice2|C0\endcsname{0}
\expandafter\def\csname cvn@ext1.ext1|neg_accept_default|craw|cosyvoice2|C0\endcsname{0}
\expandafter\def\csname cvd@ext1.ext1|neg_accept_default|craw|cosyvoice2|C0\endcsname{300}
\expandafter\def\csname cv@ext1.ext1|neg_accept_default|craw|cosyvoice2|C1b\endcsname{0.0033}
\expandafter\def\csname cvn@ext1.ext1|neg_accept_default|craw|cosyvoice2|C1b\endcsname{1}
\expandafter\def\csname cvd@ext1.ext1|neg_accept_default|craw|cosyvoice2|C1b\endcsname{300}
\expandafter\def\csname cv@ext1.ext1|neg_accept_default|craw|cosyvoice2|P1\endcsname{0}
\expandafter\def\csname cvn@ext1.ext1|neg_accept_default|craw|cosyvoice2|P1\endcsname{0}
\expandafter\def\csname cvd@ext1.ext1|neg_accept_default|craw|cosyvoice2|P1\endcsname{300}
\expandafter\def\csname cv@ext1.ext1|neg_accept_default|craw|cosyvoice2|P1+A\endcsname{0}
\expandafter\def\csname cvn@ext1.ext1|neg_accept_default|craw|cosyvoice2|P1+A\endcsname{0}
\expandafter\def\csname cvd@ext1.ext1|neg_accept_default|craw|cosyvoice2|P1+A\endcsname{300}
\expandafter\def\csname cv@ext1.ext1|neg_accept_default|craw|cosyvoice2|P2\endcsname{0.0033}
\expandafter\def\csname cvn@ext1.ext1|neg_accept_default|craw|cosyvoice2|P2\endcsname{1}
\expandafter\def\csname cvd@ext1.ext1|neg_accept_default|craw|cosyvoice2|P2\endcsname{300}
\expandafter\def\csname cv@ext1.ext1|neg_accept_default|craw|cosyvoice2|P2+A\endcsname{0.0033}
\expandafter\def\csname cvn@ext1.ext1|neg_accept_default|craw|cosyvoice2|P2+A\endcsname{1}
\expandafter\def\csname cvd@ext1.ext1|neg_accept_default|craw|cosyvoice2|P2+A\endcsname{300}
\expandafter\def\csname cv@ext1.ext1|neg_accept_default|craw|cosyvoice2|P3\endcsname{0}
\expandafter\def\csname cvn@ext1.ext1|neg_accept_default|craw|cosyvoice2|P3\endcsname{0}
\expandafter\def\csname cvd@ext1.ext1|neg_accept_default|craw|cosyvoice2|P3\endcsname{300}
\expandafter\def\csname cv@ext1.ext1|neg_accept_default|craw|cosyvoice2|P3+A\endcsname{0}
\expandafter\def\csname cvn@ext1.ext1|neg_accept_default|craw|cosyvoice2|P3+A\endcsname{0}
\expandafter\def\csname cvd@ext1.ext1|neg_accept_default|craw|cosyvoice2|P3+A\endcsname{300}
\expandafter\def\csname cv@ext1.ext1|neg_accept_default|craw|cosyvoice2|P4a\endcsname{0}
\expandafter\def\csname cvn@ext1.ext1|neg_accept_default|craw|cosyvoice2|P4a\endcsname{0}
\expandafter\def\csname cvd@ext1.ext1|neg_accept_default|craw|cosyvoice2|P4a\endcsname{300}
\expandafter\def\csname cv@ext1.ext1|neg_accept_default|craw|cosyvoice2|P4a+A\endcsname{0.0033}
\expandafter\def\csname cvn@ext1.ext1|neg_accept_default|craw|cosyvoice2|P4a+A\endcsname{1}
\expandafter\def\csname cvd@ext1.ext1|neg_accept_default|craw|cosyvoice2|P4a+A\endcsname{300}
\expandafter\def\csname cv@ext1.ext1|neg_accept_default|craw|cosyvoice2|clean\endcsname{0}
\expandafter\def\csname cvn@ext1.ext1|neg_accept_default|craw|cosyvoice2|clean\endcsname{0}
\expandafter\def\csname cvd@ext1.ext1|neg_accept_default|craw|cosyvoice2|clean\endcsname{300}
\expandafter\def\csname cv@ext1.ext1|neg_accept_default|craw|f5tts|C0\endcsname{0}
\expandafter\def\csname cvn@ext1.ext1|neg_accept_default|craw|f5tts|C0\endcsname{0}
\expandafter\def\csname cvd@ext1.ext1|neg_accept_default|craw|f5tts|C0\endcsname{298}
\expandafter\def\csname cv@ext1.ext1|neg_accept_default|craw|f5tts|C1b\endcsname{0}
\expandafter\def\csname cvn@ext1.ext1|neg_accept_default|craw|f5tts|C1b\endcsname{0}
\expandafter\def\csname cvd@ext1.ext1|neg_accept_default|craw|f5tts|C1b\endcsname{298}
\expandafter\def\csname cv@ext1.ext1|neg_accept_default|craw|f5tts|P1\endcsname{0}
\expandafter\def\csname cvn@ext1.ext1|neg_accept_default|craw|f5tts|P1\endcsname{0}
\expandafter\def\csname cvd@ext1.ext1|neg_accept_default|craw|f5tts|P1\endcsname{298}
\expandafter\def\csname cv@ext1.ext1|neg_accept_default|craw|f5tts|P1+A\endcsname{0}
\expandafter\def\csname cvn@ext1.ext1|neg_accept_default|craw|f5tts|P1+A\endcsname{0}
\expandafter\def\csname cvd@ext1.ext1|neg_accept_default|craw|f5tts|P1+A\endcsname{298}
\expandafter\def\csname cv@ext1.ext1|neg_accept_default|craw|f5tts|P2\endcsname{0.0034}
\expandafter\def\csname cvn@ext1.ext1|neg_accept_default|craw|f5tts|P2\endcsname{1}
\expandafter\def\csname cvd@ext1.ext1|neg_accept_default|craw|f5tts|P2\endcsname{298}
\expandafter\def\csname cv@ext1.ext1|neg_accept_default|craw|f5tts|P2+A\endcsname{0}
\expandafter\def\csname cvn@ext1.ext1|neg_accept_default|craw|f5tts|P2+A\endcsname{0}
\expandafter\def\csname cvd@ext1.ext1|neg_accept_default|craw|f5tts|P2+A\endcsname{298}
\expandafter\def\csname cv@ext1.ext1|neg_accept_default|craw|f5tts|P3\endcsname{0}
\expandafter\def\csname cvn@ext1.ext1|neg_accept_default|craw|f5tts|P3\endcsname{0}
\expandafter\def\csname cvd@ext1.ext1|neg_accept_default|craw|f5tts|P3\endcsname{298}
\expandafter\def\csname cv@ext1.ext1|neg_accept_default|craw|f5tts|P3+A\endcsname{0}
\expandafter\def\csname cvn@ext1.ext1|neg_accept_default|craw|f5tts|P3+A\endcsname{0}
\expandafter\def\csname cvd@ext1.ext1|neg_accept_default|craw|f5tts|P3+A\endcsname{298}
\expandafter\def\csname cv@ext1.ext1|neg_accept_default|craw|f5tts|P4a\endcsname{0}
\expandafter\def\csname cvn@ext1.ext1|neg_accept_default|craw|f5tts|P4a\endcsname{0}
\expandafter\def\csname cvd@ext1.ext1|neg_accept_default|craw|f5tts|P4a\endcsname{298}
\expandafter\def\csname cv@ext1.ext1|neg_accept_default|craw|f5tts|P4a+A\endcsname{0}
\expandafter\def\csname cvn@ext1.ext1|neg_accept_default|craw|f5tts|P4a+A\endcsname{0}
\expandafter\def\csname cvd@ext1.ext1|neg_accept_default|craw|f5tts|P4a+A\endcsname{298}
\expandafter\def\csname cv@ext1.ext1|neg_accept_default|craw|f5tts|clean\endcsname{0}
\expandafter\def\csname cvn@ext1.ext1|neg_accept_default|craw|f5tts|clean\endcsname{0}
\expandafter\def\csname cvd@ext1.ext1|neg_accept_default|craw|f5tts|clean\endcsname{298}
\expandafter\def\csname cv@ext1.ext1|neg_accept_default|perth|chatterbox|C0\endcsname{0}
\expandafter\def\csname cvn@ext1.ext1|neg_accept_default|perth|chatterbox|C0\endcsname{0}
\expandafter\def\csname cvd@ext1.ext1|neg_accept_default|perth|chatterbox|C0\endcsname{300}
\expandafter\def\csname cv@ext1.ext1|neg_accept_default|perth|chatterbox|C1b\endcsname{0}
\expandafter\def\csname cvn@ext1.ext1|neg_accept_default|perth|chatterbox|C1b\endcsname{0}
\expandafter\def\csname cvd@ext1.ext1|neg_accept_default|perth|chatterbox|C1b\endcsname{300}
\expandafter\def\csname cv@ext1.ext1|neg_accept_default|perth|chatterbox|P1\endcsname{0}
\expandafter\def\csname cvn@ext1.ext1|neg_accept_default|perth|chatterbox|P1\endcsname{0}
\expandafter\def\csname cvd@ext1.ext1|neg_accept_default|perth|chatterbox|P1\endcsname{300}
\expandafter\def\csname cv@ext1.ext1|neg_accept_default|perth|chatterbox|P1+A\endcsname{0}
\expandafter\def\csname cvn@ext1.ext1|neg_accept_default|perth|chatterbox|P1+A\endcsname{0}
\expandafter\def\csname cvd@ext1.ext1|neg_accept_default|perth|chatterbox|P1+A\endcsname{300}
\expandafter\def\csname cv@ext1.ext1|neg_accept_default|perth|chatterbox|P2\endcsname{0}
\expandafter\def\csname cvn@ext1.ext1|neg_accept_default|perth|chatterbox|P2\endcsname{0}
\expandafter\def\csname cvd@ext1.ext1|neg_accept_default|perth|chatterbox|P2\endcsname{300}
\expandafter\def\csname cv@ext1.ext1|neg_accept_default|perth|chatterbox|P2+A\endcsname{0}
\expandafter\def\csname cvn@ext1.ext1|neg_accept_default|perth|chatterbox|P2+A\endcsname{0}
\expandafter\def\csname cvd@ext1.ext1|neg_accept_default|perth|chatterbox|P2+A\endcsname{300}
\expandafter\def\csname cv@ext1.ext1|neg_accept_default|perth|chatterbox|P3\endcsname{0}
\expandafter\def\csname cvn@ext1.ext1|neg_accept_default|perth|chatterbox|P3\endcsname{0}
\expandafter\def\csname cvd@ext1.ext1|neg_accept_default|perth|chatterbox|P3\endcsname{300}
\expandafter\def\csname cv@ext1.ext1|neg_accept_default|perth|chatterbox|P3+A\endcsname{0}
\expandafter\def\csname cvn@ext1.ext1|neg_accept_default|perth|chatterbox|P3+A\endcsname{0}
\expandafter\def\csname cvd@ext1.ext1|neg_accept_default|perth|chatterbox|P3+A\endcsname{300}
\expandafter\def\csname cv@ext1.ext1|neg_accept_default|perth|chatterbox|P4a\endcsname{0}
\expandafter\def\csname cvn@ext1.ext1|neg_accept_default|perth|chatterbox|P4a\endcsname{0}
\expandafter\def\csname cvd@ext1.ext1|neg_accept_default|perth|chatterbox|P4a\endcsname{300}
\expandafter\def\csname cv@ext1.ext1|neg_accept_default|perth|chatterbox|P4a+A\endcsname{0}
\expandafter\def\csname cvn@ext1.ext1|neg_accept_default|perth|chatterbox|P4a+A\endcsname{0}
\expandafter\def\csname cvd@ext1.ext1|neg_accept_default|perth|chatterbox|P4a+A\endcsname{300}
\expandafter\def\csname cv@ext1.ext1|neg_accept_default|perth|chatterbox|clean\endcsname{0}
\expandafter\def\csname cvn@ext1.ext1|neg_accept_default|perth|chatterbox|clean\endcsname{0}
\expandafter\def\csname cvd@ext1.ext1|neg_accept_default|perth|chatterbox|clean\endcsname{300}
\expandafter\def\csname cv@ext1.ext1|neg_accept_default|perth|cosyvoice2|C0\endcsname{0}
\expandafter\def\csname cvn@ext1.ext1|neg_accept_default|perth|cosyvoice2|C0\endcsname{0}
\expandafter\def\csname cvd@ext1.ext1|neg_accept_default|perth|cosyvoice2|C0\endcsname{300}
\expandafter\def\csname cv@ext1.ext1|neg_accept_default|perth|cosyvoice2|C1b\endcsname{0}
\expandafter\def\csname cvn@ext1.ext1|neg_accept_default|perth|cosyvoice2|C1b\endcsname{0}
\expandafter\def\csname cvd@ext1.ext1|neg_accept_default|perth|cosyvoice2|C1b\endcsname{300}
\expandafter\def\csname cv@ext1.ext1|neg_accept_default|perth|cosyvoice2|P1\endcsname{0}
\expandafter\def\csname cvn@ext1.ext1|neg_accept_default|perth|cosyvoice2|P1\endcsname{0}
\expandafter\def\csname cvd@ext1.ext1|neg_accept_default|perth|cosyvoice2|P1\endcsname{300}
\expandafter\def\csname cv@ext1.ext1|neg_accept_default|perth|cosyvoice2|P1+A\endcsname{0}
\expandafter\def\csname cvn@ext1.ext1|neg_accept_default|perth|cosyvoice2|P1+A\endcsname{0}
\expandafter\def\csname cvd@ext1.ext1|neg_accept_default|perth|cosyvoice2|P1+A\endcsname{300}
\expandafter\def\csname cv@ext1.ext1|neg_accept_default|perth|cosyvoice2|P2\endcsname{0}
\expandafter\def\csname cvn@ext1.ext1|neg_accept_default|perth|cosyvoice2|P2\endcsname{0}
\expandafter\def\csname cvd@ext1.ext1|neg_accept_default|perth|cosyvoice2|P2\endcsname{300}
\expandafter\def\csname cv@ext1.ext1|neg_accept_default|perth|cosyvoice2|P2+A\endcsname{0}
\expandafter\def\csname cvn@ext1.ext1|neg_accept_default|perth|cosyvoice2|P2+A\endcsname{0}
\expandafter\def\csname cvd@ext1.ext1|neg_accept_default|perth|cosyvoice2|P2+A\endcsname{300}
\expandafter\def\csname cv@ext1.ext1|neg_accept_default|perth|cosyvoice2|P3\endcsname{0}
\expandafter\def\csname cvn@ext1.ext1|neg_accept_default|perth|cosyvoice2|P3\endcsname{0}
\expandafter\def\csname cvd@ext1.ext1|neg_accept_default|perth|cosyvoice2|P3\endcsname{300}
\expandafter\def\csname cv@ext1.ext1|neg_accept_default|perth|cosyvoice2|P3+A\endcsname{0}
\expandafter\def\csname cvn@ext1.ext1|neg_accept_default|perth|cosyvoice2|P3+A\endcsname{0}
\expandafter\def\csname cvd@ext1.ext1|neg_accept_default|perth|cosyvoice2|P3+A\endcsname{300}
\expandafter\def\csname cv@ext1.ext1|neg_accept_default|perth|cosyvoice2|P4a\endcsname{0}
\expandafter\def\csname cvn@ext1.ext1|neg_accept_default|perth|cosyvoice2|P4a\endcsname{0}
\expandafter\def\csname cvd@ext1.ext1|neg_accept_default|perth|cosyvoice2|P4a\endcsname{300}
\expandafter\def\csname cv@ext1.ext1|neg_accept_default|perth|cosyvoice2|P4a+A\endcsname{0}
\expandafter\def\csname cvn@ext1.ext1|neg_accept_default|perth|cosyvoice2|P4a+A\endcsname{0}
\expandafter\def\csname cvd@ext1.ext1|neg_accept_default|perth|cosyvoice2|P4a+A\endcsname{300}
\expandafter\def\csname cv@ext1.ext1|neg_accept_default|perth|cosyvoice2|clean\endcsname{0}
\expandafter\def\csname cvn@ext1.ext1|neg_accept_default|perth|cosyvoice2|clean\endcsname{0}
\expandafter\def\csname cvd@ext1.ext1|neg_accept_default|perth|cosyvoice2|clean\endcsname{300}
\expandafter\def\csname cv@ext1.ext1|neg_accept_default|perth|f5tts|C0\endcsname{0}
\expandafter\def\csname cvn@ext1.ext1|neg_accept_default|perth|f5tts|C0\endcsname{0}
\expandafter\def\csname cvd@ext1.ext1|neg_accept_default|perth|f5tts|C0\endcsname{298}
\expandafter\def\csname cv@ext1.ext1|neg_accept_default|perth|f5tts|C1b\endcsname{0}
\expandafter\def\csname cvn@ext1.ext1|neg_accept_default|perth|f5tts|C1b\endcsname{0}
\expandafter\def\csname cvd@ext1.ext1|neg_accept_default|perth|f5tts|C1b\endcsname{298}
\expandafter\def\csname cv@ext1.ext1|neg_accept_default|perth|f5tts|P1\endcsname{0}
\expandafter\def\csname cvn@ext1.ext1|neg_accept_default|perth|f5tts|P1\endcsname{0}
\expandafter\def\csname cvd@ext1.ext1|neg_accept_default|perth|f5tts|P1\endcsname{298}
\expandafter\def\csname cv@ext1.ext1|neg_accept_default|perth|f5tts|P1+A\endcsname{0}
\expandafter\def\csname cvn@ext1.ext1|neg_accept_default|perth|f5tts|P1+A\endcsname{0}
\expandafter\def\csname cvd@ext1.ext1|neg_accept_default|perth|f5tts|P1+A\endcsname{298}
\expandafter\def\csname cv@ext1.ext1|neg_accept_default|perth|f5tts|P2\endcsname{0}
\expandafter\def\csname cvn@ext1.ext1|neg_accept_default|perth|f5tts|P2\endcsname{0}
\expandafter\def\csname cvd@ext1.ext1|neg_accept_default|perth|f5tts|P2\endcsname{298}
\expandafter\def\csname cv@ext1.ext1|neg_accept_default|perth|f5tts|P2+A\endcsname{0}
\expandafter\def\csname cvn@ext1.ext1|neg_accept_default|perth|f5tts|P2+A\endcsname{0}
\expandafter\def\csname cvd@ext1.ext1|neg_accept_default|perth|f5tts|P2+A\endcsname{298}
\expandafter\def\csname cv@ext1.ext1|neg_accept_default|perth|f5tts|P3\endcsname{0}
\expandafter\def\csname cvn@ext1.ext1|neg_accept_default|perth|f5tts|P3\endcsname{0}
\expandafter\def\csname cvd@ext1.ext1|neg_accept_default|perth|f5tts|P3\endcsname{298}
\expandafter\def\csname cv@ext1.ext1|neg_accept_default|perth|f5tts|P3+A\endcsname{0}
\expandafter\def\csname cvn@ext1.ext1|neg_accept_default|perth|f5tts|P3+A\endcsname{0}
\expandafter\def\csname cvd@ext1.ext1|neg_accept_default|perth|f5tts|P3+A\endcsname{298}
\expandafter\def\csname cv@ext1.ext1|neg_accept_default|perth|f5tts|P4a\endcsname{0}
\expandafter\def\csname cvn@ext1.ext1|neg_accept_default|perth|f5tts|P4a\endcsname{0}
\expandafter\def\csname cvd@ext1.ext1|neg_accept_default|perth|f5tts|P4a\endcsname{298}
\expandafter\def\csname cv@ext1.ext1|neg_accept_default|perth|f5tts|P4a+A\endcsname{0}
\expandafter\def\csname cvn@ext1.ext1|neg_accept_default|perth|f5tts|P4a+A\endcsname{0}
\expandafter\def\csname cvd@ext1.ext1|neg_accept_default|perth|f5tts|P4a+A\endcsname{298}
\expandafter\def\csname cv@ext1.ext1|neg_accept_default|perth|f5tts|clean\endcsname{0}
\expandafter\def\csname cvn@ext1.ext1|neg_accept_default|perth|f5tts|clean\endcsname{0}
\expandafter\def\csname cvd@ext1.ext1|neg_accept_default|perth|f5tts|clean\endcsname{298}
\expandafter\def\csname cv@ext1.ext1|neg_accept_default|timbre|chatterbox|C0\endcsname{0.0033}
\expandafter\def\csname cvn@ext1.ext1|neg_accept_default|timbre|chatterbox|C0\endcsname{1}
\expandafter\def\csname cvd@ext1.ext1|neg_accept_default|timbre|chatterbox|C0\endcsname{300}
\expandafter\def\csname cv@ext1.ext1|neg_accept_default|timbre|chatterbox|C1b\endcsname{0}
\expandafter\def\csname cvn@ext1.ext1|neg_accept_default|timbre|chatterbox|C1b\endcsname{0}
\expandafter\def\csname cvd@ext1.ext1|neg_accept_default|timbre|chatterbox|C1b\endcsname{300}
\expandafter\def\csname cv@ext1.ext1|neg_accept_default|timbre|chatterbox|P1\endcsname{0}
\expandafter\def\csname cvn@ext1.ext1|neg_accept_default|timbre|chatterbox|P1\endcsname{0}
\expandafter\def\csname cvd@ext1.ext1|neg_accept_default|timbre|chatterbox|P1\endcsname{300}
\expandafter\def\csname cv@ext1.ext1|neg_accept_default|timbre|chatterbox|P1+A\endcsname{0.0033}
\expandafter\def\csname cvn@ext1.ext1|neg_accept_default|timbre|chatterbox|P1+A\endcsname{1}
\expandafter\def\csname cvd@ext1.ext1|neg_accept_default|timbre|chatterbox|P1+A\endcsname{300}
\expandafter\def\csname cv@ext1.ext1|neg_accept_default|timbre|chatterbox|P2\endcsname{0}
\expandafter\def\csname cvn@ext1.ext1|neg_accept_default|timbre|chatterbox|P2\endcsname{0}
\expandafter\def\csname cvd@ext1.ext1|neg_accept_default|timbre|chatterbox|P2\endcsname{300}
\expandafter\def\csname cv@ext1.ext1|neg_accept_default|timbre|chatterbox|P2+A\endcsname{0}
\expandafter\def\csname cvn@ext1.ext1|neg_accept_default|timbre|chatterbox|P2+A\endcsname{0}
\expandafter\def\csname cvd@ext1.ext1|neg_accept_default|timbre|chatterbox|P2+A\endcsname{300}
\expandafter\def\csname cv@ext1.ext1|neg_accept_default|timbre|chatterbox|P3\endcsname{0}
\expandafter\def\csname cvn@ext1.ext1|neg_accept_default|timbre|chatterbox|P3\endcsname{0}
\expandafter\def\csname cvd@ext1.ext1|neg_accept_default|timbre|chatterbox|P3\endcsname{300}
\expandafter\def\csname cv@ext1.ext1|neg_accept_default|timbre|chatterbox|P3+A\endcsname{0}
\expandafter\def\csname cvn@ext1.ext1|neg_accept_default|timbre|chatterbox|P3+A\endcsname{0}
\expandafter\def\csname cvd@ext1.ext1|neg_accept_default|timbre|chatterbox|P3+A\endcsname{300}
\expandafter\def\csname cv@ext1.ext1|neg_accept_default|timbre|chatterbox|P4a\endcsname{0}
\expandafter\def\csname cvn@ext1.ext1|neg_accept_default|timbre|chatterbox|P4a\endcsname{0}
\expandafter\def\csname cvd@ext1.ext1|neg_accept_default|timbre|chatterbox|P4a\endcsname{300}
\expandafter\def\csname cv@ext1.ext1|neg_accept_default|timbre|chatterbox|P4a+A\endcsname{0}
\expandafter\def\csname cvn@ext1.ext1|neg_accept_default|timbre|chatterbox|P4a+A\endcsname{0}
\expandafter\def\csname cvd@ext1.ext1|neg_accept_default|timbre|chatterbox|P4a+A\endcsname{300}
\expandafter\def\csname cv@ext1.ext1|neg_accept_default|timbre|chatterbox|clean\endcsname{0.0033}
\expandafter\def\csname cvn@ext1.ext1|neg_accept_default|timbre|chatterbox|clean\endcsname{1}
\expandafter\def\csname cvd@ext1.ext1|neg_accept_default|timbre|chatterbox|clean\endcsname{300}
\expandafter\def\csname cv@ext1.ext1|neg_accept_default|timbre|cosyvoice2|C0\endcsname{0}
\expandafter\def\csname cvn@ext1.ext1|neg_accept_default|timbre|cosyvoice2|C0\endcsname{0}
\expandafter\def\csname cvd@ext1.ext1|neg_accept_default|timbre|cosyvoice2|C0\endcsname{300}
\expandafter\def\csname cv@ext1.ext1|neg_accept_default|timbre|cosyvoice2|C1b\endcsname{0}
\expandafter\def\csname cvn@ext1.ext1|neg_accept_default|timbre|cosyvoice2|C1b\endcsname{0}
\expandafter\def\csname cvd@ext1.ext1|neg_accept_default|timbre|cosyvoice2|C1b\endcsname{300}
\expandafter\def\csname cv@ext1.ext1|neg_accept_default|timbre|cosyvoice2|P1\endcsname{0}
\expandafter\def\csname cvn@ext1.ext1|neg_accept_default|timbre|cosyvoice2|P1\endcsname{0}
\expandafter\def\csname cvd@ext1.ext1|neg_accept_default|timbre|cosyvoice2|P1\endcsname{300}
\expandafter\def\csname cv@ext1.ext1|neg_accept_default|timbre|cosyvoice2|P1+A\endcsname{0}
\expandafter\def\csname cvn@ext1.ext1|neg_accept_default|timbre|cosyvoice2|P1+A\endcsname{0}
\expandafter\def\csname cvd@ext1.ext1|neg_accept_default|timbre|cosyvoice2|P1+A\endcsname{300}
\expandafter\def\csname cv@ext1.ext1|neg_accept_default|timbre|cosyvoice2|P2\endcsname{0}
\expandafter\def\csname cvn@ext1.ext1|neg_accept_default|timbre|cosyvoice2|P2\endcsname{0}
\expandafter\def\csname cvd@ext1.ext1|neg_accept_default|timbre|cosyvoice2|P2\endcsname{300}
\expandafter\def\csname cv@ext1.ext1|neg_accept_default|timbre|cosyvoice2|P2+A\endcsname{0}
\expandafter\def\csname cvn@ext1.ext1|neg_accept_default|timbre|cosyvoice2|P2+A\endcsname{0}
\expandafter\def\csname cvd@ext1.ext1|neg_accept_default|timbre|cosyvoice2|P2+A\endcsname{300}
\expandafter\def\csname cv@ext1.ext1|neg_accept_default|timbre|cosyvoice2|P3\endcsname{0}
\expandafter\def\csname cvn@ext1.ext1|neg_accept_default|timbre|cosyvoice2|P3\endcsname{0}
\expandafter\def\csname cvd@ext1.ext1|neg_accept_default|timbre|cosyvoice2|P3\endcsname{300}
\expandafter\def\csname cv@ext1.ext1|neg_accept_default|timbre|cosyvoice2|P3+A\endcsname{0}
\expandafter\def\csname cvn@ext1.ext1|neg_accept_default|timbre|cosyvoice2|P3+A\endcsname{0}
\expandafter\def\csname cvd@ext1.ext1|neg_accept_default|timbre|cosyvoice2|P3+A\endcsname{300}
\expandafter\def\csname cv@ext1.ext1|neg_accept_default|timbre|cosyvoice2|P4a\endcsname{0}
\expandafter\def\csname cvn@ext1.ext1|neg_accept_default|timbre|cosyvoice2|P4a\endcsname{0}
\expandafter\def\csname cvd@ext1.ext1|neg_accept_default|timbre|cosyvoice2|P4a\endcsname{300}
\expandafter\def\csname cv@ext1.ext1|neg_accept_default|timbre|cosyvoice2|P4a+A\endcsname{0}
\expandafter\def\csname cvn@ext1.ext1|neg_accept_default|timbre|cosyvoice2|P4a+A\endcsname{0}
\expandafter\def\csname cvd@ext1.ext1|neg_accept_default|timbre|cosyvoice2|P4a+A\endcsname{300}
\expandafter\def\csname cv@ext1.ext1|neg_accept_default|timbre|cosyvoice2|clean\endcsname{0}
\expandafter\def\csname cvn@ext1.ext1|neg_accept_default|timbre|cosyvoice2|clean\endcsname{0}
\expandafter\def\csname cvd@ext1.ext1|neg_accept_default|timbre|cosyvoice2|clean\endcsname{300}
\expandafter\def\csname cv@ext1.ext1|neg_accept_default|timbre|f5tts|C0\endcsname{0}
\expandafter\def\csname cvn@ext1.ext1|neg_accept_default|timbre|f5tts|C0\endcsname{0}
\expandafter\def\csname cvd@ext1.ext1|neg_accept_default|timbre|f5tts|C0\endcsname{298}
\expandafter\def\csname cv@ext1.ext1|neg_accept_default|timbre|f5tts|C1b\endcsname{0}
\expandafter\def\csname cvn@ext1.ext1|neg_accept_default|timbre|f5tts|C1b\endcsname{0}
\expandafter\def\csname cvd@ext1.ext1|neg_accept_default|timbre|f5tts|C1b\endcsname{298}
\expandafter\def\csname cv@ext1.ext1|neg_accept_default|timbre|f5tts|P1\endcsname{0}
\expandafter\def\csname cvn@ext1.ext1|neg_accept_default|timbre|f5tts|P1\endcsname{0}
\expandafter\def\csname cvd@ext1.ext1|neg_accept_default|timbre|f5tts|P1\endcsname{298}
\expandafter\def\csname cv@ext1.ext1|neg_accept_default|timbre|f5tts|P1+A\endcsname{0}
\expandafter\def\csname cvn@ext1.ext1|neg_accept_default|timbre|f5tts|P1+A\endcsname{0}
\expandafter\def\csname cvd@ext1.ext1|neg_accept_default|timbre|f5tts|P1+A\endcsname{298}
\expandafter\def\csname cv@ext1.ext1|neg_accept_default|timbre|f5tts|P2\endcsname{0}
\expandafter\def\csname cvn@ext1.ext1|neg_accept_default|timbre|f5tts|P2\endcsname{0}
\expandafter\def\csname cvd@ext1.ext1|neg_accept_default|timbre|f5tts|P2\endcsname{298}
\expandafter\def\csname cv@ext1.ext1|neg_accept_default|timbre|f5tts|P2+A\endcsname{0}
\expandafter\def\csname cvn@ext1.ext1|neg_accept_default|timbre|f5tts|P2+A\endcsname{0}
\expandafter\def\csname cvd@ext1.ext1|neg_accept_default|timbre|f5tts|P2+A\endcsname{298}
\expandafter\def\csname cv@ext1.ext1|neg_accept_default|timbre|f5tts|P3\endcsname{0}
\expandafter\def\csname cvn@ext1.ext1|neg_accept_default|timbre|f5tts|P3\endcsname{0}
\expandafter\def\csname cvd@ext1.ext1|neg_accept_default|timbre|f5tts|P3\endcsname{298}
\expandafter\def\csname cv@ext1.ext1|neg_accept_default|timbre|f5tts|P3+A\endcsname{0}
\expandafter\def\csname cvn@ext1.ext1|neg_accept_default|timbre|f5tts|P3+A\endcsname{0}
\expandafter\def\csname cvd@ext1.ext1|neg_accept_default|timbre|f5tts|P3+A\endcsname{298}
\expandafter\def\csname cv@ext1.ext1|neg_accept_default|timbre|f5tts|P4a\endcsname{0.0034}
\expandafter\def\csname cvn@ext1.ext1|neg_accept_default|timbre|f5tts|P4a\endcsname{1}
\expandafter\def\csname cvd@ext1.ext1|neg_accept_default|timbre|f5tts|P4a\endcsname{298}
\expandafter\def\csname cv@ext1.ext1|neg_accept_default|timbre|f5tts|P4a+A\endcsname{0.0034}
\expandafter\def\csname cvn@ext1.ext1|neg_accept_default|timbre|f5tts|P4a+A\endcsname{1}
\expandafter\def\csname cvd@ext1.ext1|neg_accept_default|timbre|f5tts|P4a+A\endcsname{298}
\expandafter\def\csname cv@ext1.ext1|neg_accept_default|timbre|f5tts|clean\endcsname{0}
\expandafter\def\csname cvn@ext1.ext1|neg_accept_default|timbre|f5tts|clean\endcsname{0}
\expandafter\def\csname cvd@ext1.ext1|neg_accept_default|timbre|f5tts|clean\endcsname{298}
\expandafter\def\csname cv@ext1.ext1|paired_diff_calibrated|audioseal_base_a0.5|payload16|chatterbox|C0\endcsname{3.0}
\expandafter\def\csname cvlo@ext1.ext1|paired_diff_calibrated|audioseal_base_a0.5|payload16|chatterbox|C0\endcsname{1.3}
\expandafter\def\csname cvhi@ext1.ext1|paired_diff_calibrated|audioseal_base_a0.5|payload16|chatterbox|C0\endcsname{5.3}
\expandafter\def\csname cvd@ext1.ext1|paired_diff_calibrated|audioseal_base_a0.5|payload16|chatterbox|C0\endcsname{300}
\expandafter\def\csname cv@ext1.ext1|paired_diff_calibrated|audioseal_base_a0.5|payload16|chatterbox|P1\endcsname{0.3}
\expandafter\def\csname cvlo@ext1.ext1|paired_diff_calibrated|audioseal_base_a0.5|payload16|chatterbox|P1\endcsname{0.0}
\expandafter\def\csname cvhi@ext1.ext1|paired_diff_calibrated|audioseal_base_a0.5|payload16|chatterbox|P1\endcsname{1.0}
\expandafter\def\csname cvd@ext1.ext1|paired_diff_calibrated|audioseal_base_a0.5|payload16|chatterbox|P1\endcsname{300}
\expandafter\def\csname cv@ext1.ext1|paired_diff_calibrated|audioseal_base_a0.5|payload16|chatterbox|P1+A\endcsname{0.0}
\expandafter\def\csname cvlo@ext1.ext1|paired_diff_calibrated|audioseal_base_a0.5|payload16|chatterbox|P1+A\endcsname{0.0}
\expandafter\def\csname cvhi@ext1.ext1|paired_diff_calibrated|audioseal_base_a0.5|payload16|chatterbox|P1+A\endcsname{0.0}
\expandafter\def\csname cvd@ext1.ext1|paired_diff_calibrated|audioseal_base_a0.5|payload16|chatterbox|P1+A\endcsname{300}
\expandafter\def\csname cv@ext1.ext1|paired_diff_calibrated|audioseal_base_a0.5|payload16|chatterbox|P2\endcsname{34.7}
\expandafter\def\csname cvlo@ext1.ext1|paired_diff_calibrated|audioseal_base_a0.5|payload16|chatterbox|P2\endcsname{26.2}
\expandafter\def\csname cvhi@ext1.ext1|paired_diff_calibrated|audioseal_base_a0.5|payload16|chatterbox|P2\endcsname{43.1}
\expandafter\def\csname cvd@ext1.ext1|paired_diff_calibrated|audioseal_base_a0.5|payload16|chatterbox|P2\endcsname{300}
\expandafter\def\csname cv@ext1.ext1|paired_diff_calibrated|audioseal_base_a0.5|payload16|chatterbox|P2+A\endcsname{0.0}
\expandafter\def\csname cvlo@ext1.ext1|paired_diff_calibrated|audioseal_base_a0.5|payload16|chatterbox|P2+A\endcsname{0.0}
\expandafter\def\csname cvhi@ext1.ext1|paired_diff_calibrated|audioseal_base_a0.5|payload16|chatterbox|P2+A\endcsname{0.0}
\expandafter\def\csname cvd@ext1.ext1|paired_diff_calibrated|audioseal_base_a0.5|payload16|chatterbox|P2+A\endcsname{300}
\expandafter\def\csname cv@ext1.ext1|paired_diff_calibrated|audioseal_base_a0.5|payload16|chatterbox|P3\endcsname{0.0}
\expandafter\def\csname cvlo@ext1.ext1|paired_diff_calibrated|audioseal_base_a0.5|payload16|chatterbox|P3\endcsname{0.0}
\expandafter\def\csname cvhi@ext1.ext1|paired_diff_calibrated|audioseal_base_a0.5|payload16|chatterbox|P3\endcsname{0.0}
\expandafter\def\csname cvd@ext1.ext1|paired_diff_calibrated|audioseal_base_a0.5|payload16|chatterbox|P3\endcsname{300}
\expandafter\def\csname cv@ext1.ext1|paired_diff_calibrated|audioseal_base_a0.5|payload16|chatterbox|P3+A\endcsname{0.0}
\expandafter\def\csname cvlo@ext1.ext1|paired_diff_calibrated|audioseal_base_a0.5|payload16|chatterbox|P3+A\endcsname{0.0}
\expandafter\def\csname cvhi@ext1.ext1|paired_diff_calibrated|audioseal_base_a0.5|payload16|chatterbox|P3+A\endcsname{0.0}
\expandafter\def\csname cvd@ext1.ext1|paired_diff_calibrated|audioseal_base_a0.5|payload16|chatterbox|P3+A\endcsname{300}
\expandafter\def\csname cv@ext1.ext1|paired_diff_calibrated|audioseal_base_a0.5|payload16|chatterbox|P4a\endcsname{0.0}
\expandafter\def\csname cvlo@ext1.ext1|paired_diff_calibrated|audioseal_base_a0.5|payload16|chatterbox|P4a\endcsname{0.0}
\expandafter\def\csname cvhi@ext1.ext1|paired_diff_calibrated|audioseal_base_a0.5|payload16|chatterbox|P4a\endcsname{0.0}
\expandafter\def\csname cvd@ext1.ext1|paired_diff_calibrated|audioseal_base_a0.5|payload16|chatterbox|P4a\endcsname{300}
\expandafter\def\csname cv@ext1.ext1|paired_diff_calibrated|audioseal_base_a0.5|payload16|chatterbox|P4a+A\endcsname{0.0}
\expandafter\def\csname cvlo@ext1.ext1|paired_diff_calibrated|audioseal_base_a0.5|payload16|chatterbox|P4a+A\endcsname{0.0}
\expandafter\def\csname cvhi@ext1.ext1|paired_diff_calibrated|audioseal_base_a0.5|payload16|chatterbox|P4a+A\endcsname{0.0}
\expandafter\def\csname cvd@ext1.ext1|paired_diff_calibrated|audioseal_base_a0.5|payload16|chatterbox|P4a+A\endcsname{300}
\expandafter\def\csname cv@ext1.ext1|paired_diff_calibrated|audioseal_base_a0.5|payload16|cosyvoice2|C0\endcsname{3.0}
\expandafter\def\csname cvlo@ext1.ext1|paired_diff_calibrated|audioseal_base_a0.5|payload16|cosyvoice2|C0\endcsname{1.3}
\expandafter\def\csname cvhi@ext1.ext1|paired_diff_calibrated|audioseal_base_a0.5|payload16|cosyvoice2|C0\endcsname{5.3}
\expandafter\def\csname cvd@ext1.ext1|paired_diff_calibrated|audioseal_base_a0.5|payload16|cosyvoice2|C0\endcsname{300}
\expandafter\def\csname cv@ext1.ext1|paired_diff_calibrated|audioseal_base_a0.5|payload16|cosyvoice2|P1\endcsname{0.0}
\expandafter\def\csname cvlo@ext1.ext1|paired_diff_calibrated|audioseal_base_a0.5|payload16|cosyvoice2|P1\endcsname{0.0}
\expandafter\def\csname cvhi@ext1.ext1|paired_diff_calibrated|audioseal_base_a0.5|payload16|cosyvoice2|P1\endcsname{0.0}
\expandafter\def\csname cvd@ext1.ext1|paired_diff_calibrated|audioseal_base_a0.5|payload16|cosyvoice2|P1\endcsname{300}
\expandafter\def\csname cv@ext1.ext1|paired_diff_calibrated|audioseal_base_a0.5|payload16|cosyvoice2|P1+A\endcsname{0.0}
\expandafter\def\csname cvlo@ext1.ext1|paired_diff_calibrated|audioseal_base_a0.5|payload16|cosyvoice2|P1+A\endcsname{0.0}
\expandafter\def\csname cvhi@ext1.ext1|paired_diff_calibrated|audioseal_base_a0.5|payload16|cosyvoice2|P1+A\endcsname{0.0}
\expandafter\def\csname cvd@ext1.ext1|paired_diff_calibrated|audioseal_base_a0.5|payload16|cosyvoice2|P1+A\endcsname{300}
\expandafter\def\csname cv@ext1.ext1|paired_diff_calibrated|audioseal_base_a0.5|payload16|cosyvoice2|P2\endcsname{40.7}
\expandafter\def\csname cvlo@ext1.ext1|paired_diff_calibrated|audioseal_base_a0.5|payload16|cosyvoice2|P2\endcsname{32.6}
\expandafter\def\csname cvhi@ext1.ext1|paired_diff_calibrated|audioseal_base_a0.5|payload16|cosyvoice2|P2\endcsname{48.5}
\expandafter\def\csname cvd@ext1.ext1|paired_diff_calibrated|audioseal_base_a0.5|payload16|cosyvoice2|P2\endcsname{300}
\expandafter\def\csname cv@ext1.ext1|paired_diff_calibrated|audioseal_base_a0.5|payload16|cosyvoice2|P2+A\endcsname{0.0}
\expandafter\def\csname cvlo@ext1.ext1|paired_diff_calibrated|audioseal_base_a0.5|payload16|cosyvoice2|P2+A\endcsname{0.0}
\expandafter\def\csname cvhi@ext1.ext1|paired_diff_calibrated|audioseal_base_a0.5|payload16|cosyvoice2|P2+A\endcsname{0.0}
\expandafter\def\csname cvd@ext1.ext1|paired_diff_calibrated|audioseal_base_a0.5|payload16|cosyvoice2|P2+A\endcsname{300}
\expandafter\def\csname cv@ext1.ext1|paired_diff_calibrated|audioseal_base_a0.5|payload16|cosyvoice2|P3\endcsname{0.0}
\expandafter\def\csname cvlo@ext1.ext1|paired_diff_calibrated|audioseal_base_a0.5|payload16|cosyvoice2|P3\endcsname{0.0}
\expandafter\def\csname cvhi@ext1.ext1|paired_diff_calibrated|audioseal_base_a0.5|payload16|cosyvoice2|P3\endcsname{0.0}
\expandafter\def\csname cvd@ext1.ext1|paired_diff_calibrated|audioseal_base_a0.5|payload16|cosyvoice2|P3\endcsname{300}
\expandafter\def\csname cv@ext1.ext1|paired_diff_calibrated|audioseal_base_a0.5|payload16|cosyvoice2|P3+A\endcsname{0.0}
\expandafter\def\csname cvlo@ext1.ext1|paired_diff_calibrated|audioseal_base_a0.5|payload16|cosyvoice2|P3+A\endcsname{0.0}
\expandafter\def\csname cvhi@ext1.ext1|paired_diff_calibrated|audioseal_base_a0.5|payload16|cosyvoice2|P3+A\endcsname{0.0}
\expandafter\def\csname cvd@ext1.ext1|paired_diff_calibrated|audioseal_base_a0.5|payload16|cosyvoice2|P3+A\endcsname{300}
\expandafter\def\csname cv@ext1.ext1|paired_diff_calibrated|audioseal_base_a0.5|payload16|cosyvoice2|P4a\endcsname{0.0}
\expandafter\def\csname cvlo@ext1.ext1|paired_diff_calibrated|audioseal_base_a0.5|payload16|cosyvoice2|P4a\endcsname{0.0}
\expandafter\def\csname cvhi@ext1.ext1|paired_diff_calibrated|audioseal_base_a0.5|payload16|cosyvoice2|P4a\endcsname{0.0}
\expandafter\def\csname cvd@ext1.ext1|paired_diff_calibrated|audioseal_base_a0.5|payload16|cosyvoice2|P4a\endcsname{300}
\expandafter\def\csname cv@ext1.ext1|paired_diff_calibrated|audioseal_base_a0.5|payload16|cosyvoice2|P4a+A\endcsname{0.0}
\expandafter\def\csname cvlo@ext1.ext1|paired_diff_calibrated|audioseal_base_a0.5|payload16|cosyvoice2|P4a+A\endcsname{0.0}
\expandafter\def\csname cvhi@ext1.ext1|paired_diff_calibrated|audioseal_base_a0.5|payload16|cosyvoice2|P4a+A\endcsname{0.0}
\expandafter\def\csname cvd@ext1.ext1|paired_diff_calibrated|audioseal_base_a0.5|payload16|cosyvoice2|P4a+A\endcsname{300}
\expandafter\def\csname cv@ext1.ext1|paired_diff_calibrated|audioseal_base_a0.5|payload16|f5tts|C0\endcsname{3.0}
\expandafter\def\csname cvlo@ext1.ext1|paired_diff_calibrated|audioseal_base_a0.5|payload16|f5tts|C0\endcsname{1.3}
\expandafter\def\csname cvhi@ext1.ext1|paired_diff_calibrated|audioseal_base_a0.5|payload16|f5tts|C0\endcsname{5.3}
\expandafter\def\csname cvd@ext1.ext1|paired_diff_calibrated|audioseal_base_a0.5|payload16|f5tts|C0\endcsname{298}
\expandafter\def\csname cv@ext1.ext1|paired_diff_calibrated|audioseal_base_a0.5|payload16|f5tts|P1\endcsname{0.0}
\expandafter\def\csname cvlo@ext1.ext1|paired_diff_calibrated|audioseal_base_a0.5|payload16|f5tts|P1\endcsname{0.0}
\expandafter\def\csname cvhi@ext1.ext1|paired_diff_calibrated|audioseal_base_a0.5|payload16|f5tts|P1\endcsname{0.0}
\expandafter\def\csname cvd@ext1.ext1|paired_diff_calibrated|audioseal_base_a0.5|payload16|f5tts|P1\endcsname{298}
\expandafter\def\csname cv@ext1.ext1|paired_diff_calibrated|audioseal_base_a0.5|payload16|f5tts|P1+A\endcsname{0.0}
\expandafter\def\csname cvlo@ext1.ext1|paired_diff_calibrated|audioseal_base_a0.5|payload16|f5tts|P1+A\endcsname{0.0}
\expandafter\def\csname cvhi@ext1.ext1|paired_diff_calibrated|audioseal_base_a0.5|payload16|f5tts|P1+A\endcsname{0.0}
\expandafter\def\csname cvd@ext1.ext1|paired_diff_calibrated|audioseal_base_a0.5|payload16|f5tts|P1+A\endcsname{298}
\expandafter\def\csname cv@ext1.ext1|paired_diff_calibrated|audioseal_base_a0.5|payload16|f5tts|P2\endcsname{29.9}
\expandafter\def\csname cvlo@ext1.ext1|paired_diff_calibrated|audioseal_base_a0.5|payload16|f5tts|P2\endcsname{21.8}
\expandafter\def\csname cvhi@ext1.ext1|paired_diff_calibrated|audioseal_base_a0.5|payload16|f5tts|P2\endcsname{37.8}
\expandafter\def\csname cvd@ext1.ext1|paired_diff_calibrated|audioseal_base_a0.5|payload16|f5tts|P2\endcsname{298}
\expandafter\def\csname cv@ext1.ext1|paired_diff_calibrated|audioseal_base_a0.5|payload16|f5tts|P2+A\endcsname{0.0}
\expandafter\def\csname cvlo@ext1.ext1|paired_diff_calibrated|audioseal_base_a0.5|payload16|f5tts|P2+A\endcsname{0.0}
\expandafter\def\csname cvhi@ext1.ext1|paired_diff_calibrated|audioseal_base_a0.5|payload16|f5tts|P2+A\endcsname{0.0}
\expandafter\def\csname cvd@ext1.ext1|paired_diff_calibrated|audioseal_base_a0.5|payload16|f5tts|P2+A\endcsname{298}
\expandafter\def\csname cv@ext1.ext1|paired_diff_calibrated|audioseal_base_a0.5|payload16|f5tts|P3\endcsname{0.3}
\expandafter\def\csname cvlo@ext1.ext1|paired_diff_calibrated|audioseal_base_a0.5|payload16|f5tts|P3\endcsname{0.0}
\expandafter\def\csname cvhi@ext1.ext1|paired_diff_calibrated|audioseal_base_a0.5|payload16|f5tts|P3\endcsname{1.0}
\expandafter\def\csname cvd@ext1.ext1|paired_diff_calibrated|audioseal_base_a0.5|payload16|f5tts|P3\endcsname{298}
\expandafter\def\csname cv@ext1.ext1|paired_diff_calibrated|audioseal_base_a0.5|payload16|f5tts|P3+A\endcsname{0.0}
\expandafter\def\csname cvlo@ext1.ext1|paired_diff_calibrated|audioseal_base_a0.5|payload16|f5tts|P3+A\endcsname{0.0}
\expandafter\def\csname cvhi@ext1.ext1|paired_diff_calibrated|audioseal_base_a0.5|payload16|f5tts|P3+A\endcsname{0.0}
\expandafter\def\csname cvd@ext1.ext1|paired_diff_calibrated|audioseal_base_a0.5|payload16|f5tts|P3+A\endcsname{298}
\expandafter\def\csname cv@ext1.ext1|paired_diff_calibrated|audioseal_base_a0.5|payload16|f5tts|P4a\endcsname{0.0}
\expandafter\def\csname cvlo@ext1.ext1|paired_diff_calibrated|audioseal_base_a0.5|payload16|f5tts|P4a\endcsname{0.0}
\expandafter\def\csname cvhi@ext1.ext1|paired_diff_calibrated|audioseal_base_a0.5|payload16|f5tts|P4a\endcsname{0.0}
\expandafter\def\csname cvd@ext1.ext1|paired_diff_calibrated|audioseal_base_a0.5|payload16|f5tts|P4a\endcsname{298}
\expandafter\def\csname cv@ext1.ext1|paired_diff_calibrated|audioseal_base_a0.5|payload16|f5tts|P4a+A\endcsname{0.0}
\expandafter\def\csname cvlo@ext1.ext1|paired_diff_calibrated|audioseal_base_a0.5|payload16|f5tts|P4a+A\endcsname{0.0}
\expandafter\def\csname cvhi@ext1.ext1|paired_diff_calibrated|audioseal_base_a0.5|payload16|f5tts|P4a+A\endcsname{0.0}
\expandafter\def\csname cvd@ext1.ext1|paired_diff_calibrated|audioseal_base_a0.5|payload16|f5tts|P4a+A\endcsname{298}
\expandafter\def\csname cv@ext1.ext1|paired_diff_calibrated|audioseal_base_a0.5|presence|chatterbox|C0\endcsname{0.0}
\expandafter\def\csname cvlo@ext1.ext1|paired_diff_calibrated|audioseal_base_a0.5|presence|chatterbox|C0\endcsname{0.0}
\expandafter\def\csname cvhi@ext1.ext1|paired_diff_calibrated|audioseal_base_a0.5|presence|chatterbox|C0\endcsname{0.0}
\expandafter\def\csname cvd@ext1.ext1|paired_diff_calibrated|audioseal_base_a0.5|presence|chatterbox|C0\endcsname{300}
\expandafter\def\csname cv@ext1.ext1|paired_diff_calibrated|audioseal_base_a0.5|presence|chatterbox|P1\endcsname{-1.7}
\expandafter\def\csname cvlo@ext1.ext1|paired_diff_calibrated|audioseal_base_a0.5|presence|chatterbox|P1\endcsname{-4.3}
\expandafter\def\csname cvhi@ext1.ext1|paired_diff_calibrated|audioseal_base_a0.5|presence|chatterbox|P1\endcsname{0.7}
\expandafter\def\csname cvd@ext1.ext1|paired_diff_calibrated|audioseal_base_a0.5|presence|chatterbox|P1\endcsname{300}
\expandafter\def\csname cv@ext1.ext1|paired_diff_calibrated|audioseal_base_a0.5|presence|chatterbox|P1+A\endcsname{0.3}
\expandafter\def\csname cvlo@ext1.ext1|paired_diff_calibrated|audioseal_base_a0.5|presence|chatterbox|P1+A\endcsname{-0.7}
\expandafter\def\csname cvhi@ext1.ext1|paired_diff_calibrated|audioseal_base_a0.5|presence|chatterbox|P1+A\endcsname{1.7}
\expandafter\def\csname cvd@ext1.ext1|paired_diff_calibrated|audioseal_base_a0.5|presence|chatterbox|P1+A\endcsname{300}
\expandafter\def\csname cv@ext1.ext1|paired_diff_calibrated|audioseal_base_a0.5|presence|chatterbox|P2\endcsname{35.7}
\expandafter\def\csname cvlo@ext1.ext1|paired_diff_calibrated|audioseal_base_a0.5|presence|chatterbox|P2\endcsname{26.6}
\expandafter\def\csname cvhi@ext1.ext1|paired_diff_calibrated|audioseal_base_a0.5|presence|chatterbox|P2\endcsname{44.4}
\expandafter\def\csname cvd@ext1.ext1|paired_diff_calibrated|audioseal_base_a0.5|presence|chatterbox|P2\endcsname{300}
\expandafter\def\csname cv@ext1.ext1|paired_diff_calibrated|audioseal_base_a0.5|presence|chatterbox|P2+A\endcsname{0.0}
\expandafter\def\csname cvlo@ext1.ext1|paired_diff_calibrated|audioseal_base_a0.5|presence|chatterbox|P2+A\endcsname{-1.0}
\expandafter\def\csname cvhi@ext1.ext1|paired_diff_calibrated|audioseal_base_a0.5|presence|chatterbox|P2+A\endcsname{1.0}
\expandafter\def\csname cvd@ext1.ext1|paired_diff_calibrated|audioseal_base_a0.5|presence|chatterbox|P2+A\endcsname{300}
\expandafter\def\csname cv@ext1.ext1|paired_diff_calibrated|audioseal_base_a0.5|presence|chatterbox|P3\endcsname{0.3}
\expandafter\def\csname cvlo@ext1.ext1|paired_diff_calibrated|audioseal_base_a0.5|presence|chatterbox|P3\endcsname{0.0}
\expandafter\def\csname cvhi@ext1.ext1|paired_diff_calibrated|audioseal_base_a0.5|presence|chatterbox|P3\endcsname{1.0}
\expandafter\def\csname cvd@ext1.ext1|paired_diff_calibrated|audioseal_base_a0.5|presence|chatterbox|P3\endcsname{300}
\expandafter\def\csname cv@ext1.ext1|paired_diff_calibrated|audioseal_base_a0.5|presence|chatterbox|P3+A\endcsname{0.0}
\expandafter\def\csname cvlo@ext1.ext1|paired_diff_calibrated|audioseal_base_a0.5|presence|chatterbox|P3+A\endcsname{0.0}
\expandafter\def\csname cvhi@ext1.ext1|paired_diff_calibrated|audioseal_base_a0.5|presence|chatterbox|P3+A\endcsname{0.0}
\expandafter\def\csname cvd@ext1.ext1|paired_diff_calibrated|audioseal_base_a0.5|presence|chatterbox|P3+A\endcsname{300}
\expandafter\def\csname cv@ext1.ext1|paired_diff_calibrated|audioseal_base_a0.5|presence|chatterbox|P4a\endcsname{0.0}
\expandafter\def\csname cvlo@ext1.ext1|paired_diff_calibrated|audioseal_base_a0.5|presence|chatterbox|P4a\endcsname{0.0}
\expandafter\def\csname cvhi@ext1.ext1|paired_diff_calibrated|audioseal_base_a0.5|presence|chatterbox|P4a\endcsname{0.0}
\expandafter\def\csname cvd@ext1.ext1|paired_diff_calibrated|audioseal_base_a0.5|presence|chatterbox|P4a\endcsname{300}
\expandafter\def\csname cv@ext1.ext1|paired_diff_calibrated|audioseal_base_a0.5|presence|chatterbox|P4a+A\endcsname{0.0}
\expandafter\def\csname cvlo@ext1.ext1|paired_diff_calibrated|audioseal_base_a0.5|presence|chatterbox|P4a+A\endcsname{0.0}
\expandafter\def\csname cvhi@ext1.ext1|paired_diff_calibrated|audioseal_base_a0.5|presence|chatterbox|P4a+A\endcsname{0.0}
\expandafter\def\csname cvd@ext1.ext1|paired_diff_calibrated|audioseal_base_a0.5|presence|chatterbox|P4a+A\endcsname{300}
\expandafter\def\csname cv@ext1.ext1|paired_diff_calibrated|audioseal_base_a0.5|presence|cosyvoice2|C0\endcsname{0.0}
\expandafter\def\csname cvlo@ext1.ext1|paired_diff_calibrated|audioseal_base_a0.5|presence|cosyvoice2|C0\endcsname{0.0}
\expandafter\def\csname cvhi@ext1.ext1|paired_diff_calibrated|audioseal_base_a0.5|presence|cosyvoice2|C0\endcsname{0.0}
\expandafter\def\csname cvd@ext1.ext1|paired_diff_calibrated|audioseal_base_a0.5|presence|cosyvoice2|C0\endcsname{300}
\expandafter\def\csname cv@ext1.ext1|paired_diff_calibrated|audioseal_base_a0.5|presence|cosyvoice2|P1\endcsname{-0.3}
\expandafter\def\csname cvlo@ext1.ext1|paired_diff_calibrated|audioseal_base_a0.5|presence|cosyvoice2|P1\endcsname{-3.3}
\expandafter\def\csname cvhi@ext1.ext1|paired_diff_calibrated|audioseal_base_a0.5|presence|cosyvoice2|P1\endcsname{2.4}
\expandafter\def\csname cvd@ext1.ext1|paired_diff_calibrated|audioseal_base_a0.5|presence|cosyvoice2|P1\endcsname{300}
\expandafter\def\csname cv@ext1.ext1|paired_diff_calibrated|audioseal_base_a0.5|presence|cosyvoice2|P1+A\endcsname{0.7}
\expandafter\def\csname cvlo@ext1.ext1|paired_diff_calibrated|audioseal_base_a0.5|presence|cosyvoice2|P1+A\endcsname{-0.7}
\expandafter\def\csname cvhi@ext1.ext1|paired_diff_calibrated|audioseal_base_a0.5|presence|cosyvoice2|P1+A\endcsname{2.0}
\expandafter\def\csname cvd@ext1.ext1|paired_diff_calibrated|audioseal_base_a0.5|presence|cosyvoice2|P1+A\endcsname{300}
\expandafter\def\csname cv@ext1.ext1|paired_diff_calibrated|audioseal_base_a0.5|presence|cosyvoice2|P2\endcsname{42.7}
\expandafter\def\csname cvlo@ext1.ext1|paired_diff_calibrated|audioseal_base_a0.5|presence|cosyvoice2|P2\endcsname{33.8}
\expandafter\def\csname cvhi@ext1.ext1|paired_diff_calibrated|audioseal_base_a0.5|presence|cosyvoice2|P2\endcsname{50.5}
\expandafter\def\csname cvd@ext1.ext1|paired_diff_calibrated|audioseal_base_a0.5|presence|cosyvoice2|P2\endcsname{300}
\expandafter\def\csname cv@ext1.ext1|paired_diff_calibrated|audioseal_base_a0.5|presence|cosyvoice2|P2+A\endcsname{0.0}
\expandafter\def\csname cvlo@ext1.ext1|paired_diff_calibrated|audioseal_base_a0.5|presence|cosyvoice2|P2+A\endcsname{0.0}
\expandafter\def\csname cvhi@ext1.ext1|paired_diff_calibrated|audioseal_base_a0.5|presence|cosyvoice2|P2+A\endcsname{0.0}
\expandafter\def\csname cvd@ext1.ext1|paired_diff_calibrated|audioseal_base_a0.5|presence|cosyvoice2|P2+A\endcsname{300}
\expandafter\def\csname cv@ext1.ext1|paired_diff_calibrated|audioseal_base_a0.5|presence|cosyvoice2|P3\endcsname{1.3}
\expandafter\def\csname cvlo@ext1.ext1|paired_diff_calibrated|audioseal_base_a0.5|presence|cosyvoice2|P3\endcsname{0.3}
\expandafter\def\csname cvhi@ext1.ext1|paired_diff_calibrated|audioseal_base_a0.5|presence|cosyvoice2|P3\endcsname{2.7}
\expandafter\def\csname cvd@ext1.ext1|paired_diff_calibrated|audioseal_base_a0.5|presence|cosyvoice2|P3\endcsname{300}
\expandafter\def\csname cv@ext1.ext1|paired_diff_calibrated|audioseal_base_a0.5|presence|cosyvoice2|P3+A\endcsname{1.0}
\expandafter\def\csname cvlo@ext1.ext1|paired_diff_calibrated|audioseal_base_a0.5|presence|cosyvoice2|P3+A\endcsname{0.0}
\expandafter\def\csname cvhi@ext1.ext1|paired_diff_calibrated|audioseal_base_a0.5|presence|cosyvoice2|P3+A\endcsname{2.3}
\expandafter\def\csname cvd@ext1.ext1|paired_diff_calibrated|audioseal_base_a0.5|presence|cosyvoice2|P3+A\endcsname{300}
\expandafter\def\csname cv@ext1.ext1|paired_diff_calibrated|audioseal_base_a0.5|presence|cosyvoice2|P4a\endcsname{1.3}
\expandafter\def\csname cvlo@ext1.ext1|paired_diff_calibrated|audioseal_base_a0.5|presence|cosyvoice2|P4a\endcsname{0.3}
\expandafter\def\csname cvhi@ext1.ext1|paired_diff_calibrated|audioseal_base_a0.5|presence|cosyvoice2|P4a\endcsname{2.7}
\expandafter\def\csname cvd@ext1.ext1|paired_diff_calibrated|audioseal_base_a0.5|presence|cosyvoice2|P4a\endcsname{300}
\expandafter\def\csname cv@ext1.ext1|paired_diff_calibrated|audioseal_base_a0.5|presence|cosyvoice2|P4a+A\endcsname{0.7}
\expandafter\def\csname cvlo@ext1.ext1|paired_diff_calibrated|audioseal_base_a0.5|presence|cosyvoice2|P4a+A\endcsname{0.0}
\expandafter\def\csname cvhi@ext1.ext1|paired_diff_calibrated|audioseal_base_a0.5|presence|cosyvoice2|P4a+A\endcsname{1.7}
\expandafter\def\csname cvd@ext1.ext1|paired_diff_calibrated|audioseal_base_a0.5|presence|cosyvoice2|P4a+A\endcsname{300}
\expandafter\def\csname cv@ext1.ext1|paired_diff_calibrated|audioseal_base_a0.5|presence|f5tts|C0\endcsname{0.0}
\expandafter\def\csname cvlo@ext1.ext1|paired_diff_calibrated|audioseal_base_a0.5|presence|f5tts|C0\endcsname{0.0}
\expandafter\def\csname cvhi@ext1.ext1|paired_diff_calibrated|audioseal_base_a0.5|presence|f5tts|C0\endcsname{0.0}
\expandafter\def\csname cvd@ext1.ext1|paired_diff_calibrated|audioseal_base_a0.5|presence|f5tts|C0\endcsname{298}
\expandafter\def\csname cv@ext1.ext1|paired_diff_calibrated|audioseal_base_a0.5|presence|f5tts|P1\endcsname{-0.3}
\expandafter\def\csname cvlo@ext1.ext1|paired_diff_calibrated|audioseal_base_a0.5|presence|f5tts|P1\endcsname{-3.4}
\expandafter\def\csname cvhi@ext1.ext1|paired_diff_calibrated|audioseal_base_a0.5|presence|f5tts|P1\endcsname{2.7}
\expandafter\def\csname cvd@ext1.ext1|paired_diff_calibrated|audioseal_base_a0.5|presence|f5tts|P1\endcsname{298}
\expandafter\def\csname cv@ext1.ext1|paired_diff_calibrated|audioseal_base_a0.5|presence|f5tts|P1+A\endcsname{-0.3}
\expandafter\def\csname cvlo@ext1.ext1|paired_diff_calibrated|audioseal_base_a0.5|presence|f5tts|P1+A\endcsname{-1.0}
\expandafter\def\csname cvhi@ext1.ext1|paired_diff_calibrated|audioseal_base_a0.5|presence|f5tts|P1+A\endcsname{0.0}
\expandafter\def\csname cvd@ext1.ext1|paired_diff_calibrated|audioseal_base_a0.5|presence|f5tts|P1+A\endcsname{298}
\expandafter\def\csname cv@ext1.ext1|paired_diff_calibrated|audioseal_base_a0.5|presence|f5tts|P2\endcsname{25.8}
\expandafter\def\csname cvlo@ext1.ext1|paired_diff_calibrated|audioseal_base_a0.5|presence|f5tts|P2\endcsname{16.2}
\expandafter\def\csname cvhi@ext1.ext1|paired_diff_calibrated|audioseal_base_a0.5|presence|f5tts|P2\endcsname{34.6}
\expandafter\def\csname cvd@ext1.ext1|paired_diff_calibrated|audioseal_base_a0.5|presence|f5tts|P2\endcsname{298}
\expandafter\def\csname cv@ext1.ext1|paired_diff_calibrated|audioseal_base_a0.5|presence|f5tts|P2+A\endcsname{-0.3}
\expandafter\def\csname cvlo@ext1.ext1|paired_diff_calibrated|audioseal_base_a0.5|presence|f5tts|P2+A\endcsname{-1.0}
\expandafter\def\csname cvhi@ext1.ext1|paired_diff_calibrated|audioseal_base_a0.5|presence|f5tts|P2+A\endcsname{0.0}
\expandafter\def\csname cvd@ext1.ext1|paired_diff_calibrated|audioseal_base_a0.5|presence|f5tts|P2+A\endcsname{298}
\expandafter\def\csname cv@ext1.ext1|paired_diff_calibrated|audioseal_base_a0.5|presence|f5tts|P3\endcsname{0.3}
\expandafter\def\csname cvlo@ext1.ext1|paired_diff_calibrated|audioseal_base_a0.5|presence|f5tts|P3\endcsname{0.0}
\expandafter\def\csname cvhi@ext1.ext1|paired_diff_calibrated|audioseal_base_a0.5|presence|f5tts|P3\endcsname{1.0}
\expandafter\def\csname cvd@ext1.ext1|paired_diff_calibrated|audioseal_base_a0.5|presence|f5tts|P3\endcsname{298}
\expandafter\def\csname cv@ext1.ext1|paired_diff_calibrated|audioseal_base_a0.5|presence|f5tts|P3+A\endcsname{0.0}
\expandafter\def\csname cvlo@ext1.ext1|paired_diff_calibrated|audioseal_base_a0.5|presence|f5tts|P3+A\endcsname{0.0}
\expandafter\def\csname cvhi@ext1.ext1|paired_diff_calibrated|audioseal_base_a0.5|presence|f5tts|P3+A\endcsname{0.0}
\expandafter\def\csname cvd@ext1.ext1|paired_diff_calibrated|audioseal_base_a0.5|presence|f5tts|P3+A\endcsname{298}
\expandafter\def\csname cv@ext1.ext1|paired_diff_calibrated|audioseal_base_a0.5|presence|f5tts|P4a\endcsname{0.0}
\expandafter\def\csname cvlo@ext1.ext1|paired_diff_calibrated|audioseal_base_a0.5|presence|f5tts|P4a\endcsname{0.0}
\expandafter\def\csname cvhi@ext1.ext1|paired_diff_calibrated|audioseal_base_a0.5|presence|f5tts|P4a\endcsname{0.0}
\expandafter\def\csname cvd@ext1.ext1|paired_diff_calibrated|audioseal_base_a0.5|presence|f5tts|P4a\endcsname{298}
\expandafter\def\csname cv@ext1.ext1|paired_diff_calibrated|audioseal_base_a0.5|presence|f5tts|P4a+A\endcsname{0.0}
\expandafter\def\csname cvlo@ext1.ext1|paired_diff_calibrated|audioseal_base_a0.5|presence|f5tts|P4a+A\endcsname{0.0}
\expandafter\def\csname cvhi@ext1.ext1|paired_diff_calibrated|audioseal_base_a0.5|presence|f5tts|P4a+A\endcsname{0.0}
\expandafter\def\csname cvd@ext1.ext1|paired_diff_calibrated|audioseal_base_a0.5|presence|f5tts|P4a+A\endcsname{298}
\expandafter\def\csname cv@ext1.ext1|paired_diff_calibrated|audioseal_base|payload16|chatterbox|C0\endcsname{0.0}
\expandafter\def\csname cvlo@ext1.ext1|paired_diff_calibrated|audioseal_base|payload16|chatterbox|C0\endcsname{0.0}
\expandafter\def\csname cvhi@ext1.ext1|paired_diff_calibrated|audioseal_base|payload16|chatterbox|C0\endcsname{0.0}
\expandafter\def\csname cvd@ext1.ext1|paired_diff_calibrated|audioseal_base|payload16|chatterbox|C0\endcsname{300}
\expandafter\def\csname cv@ext1.ext1|paired_diff_calibrated|audioseal_base|payload16|chatterbox|P1\endcsname{0.0}
\expandafter\def\csname cvlo@ext1.ext1|paired_diff_calibrated|audioseal_base|payload16|chatterbox|P1\endcsname{0.0}
\expandafter\def\csname cvhi@ext1.ext1|paired_diff_calibrated|audioseal_base|payload16|chatterbox|P1\endcsname{0.0}
\expandafter\def\csname cvd@ext1.ext1|paired_diff_calibrated|audioseal_base|payload16|chatterbox|P1\endcsname{300}
\expandafter\def\csname cv@ext1.ext1|paired_diff_calibrated|audioseal_base|payload16|chatterbox|P1+A\endcsname{0.0}
\expandafter\def\csname cvlo@ext1.ext1|paired_diff_calibrated|audioseal_base|payload16|chatterbox|P1+A\endcsname{0.0}
\expandafter\def\csname cvhi@ext1.ext1|paired_diff_calibrated|audioseal_base|payload16|chatterbox|P1+A\endcsname{0.0}
\expandafter\def\csname cvd@ext1.ext1|paired_diff_calibrated|audioseal_base|payload16|chatterbox|P1+A\endcsname{300}
\expandafter\def\csname cv@ext1.ext1|paired_diff_calibrated|audioseal_base|payload16|chatterbox|P2\endcsname{3.3}
\expandafter\def\csname cvlo@ext1.ext1|paired_diff_calibrated|audioseal_base|payload16|chatterbox|P2\endcsname{1.3}
\expandafter\def\csname cvhi@ext1.ext1|paired_diff_calibrated|audioseal_base|payload16|chatterbox|P2\endcsname{5.9}
\expandafter\def\csname cvd@ext1.ext1|paired_diff_calibrated|audioseal_base|payload16|chatterbox|P2\endcsname{300}
\expandafter\def\csname cv@ext1.ext1|paired_diff_calibrated|audioseal_base|payload16|chatterbox|P2+A\endcsname{0.0}
\expandafter\def\csname cvlo@ext1.ext1|paired_diff_calibrated|audioseal_base|payload16|chatterbox|P2+A\endcsname{0.0}
\expandafter\def\csname cvhi@ext1.ext1|paired_diff_calibrated|audioseal_base|payload16|chatterbox|P2+A\endcsname{0.0}
\expandafter\def\csname cvd@ext1.ext1|paired_diff_calibrated|audioseal_base|payload16|chatterbox|P2+A\endcsname{300}
\expandafter\def\csname cv@ext1.ext1|paired_diff_calibrated|audioseal_base|payload16|chatterbox|P3\endcsname{0.0}
\expandafter\def\csname cvlo@ext1.ext1|paired_diff_calibrated|audioseal_base|payload16|chatterbox|P3\endcsname{0.0}
\expandafter\def\csname cvhi@ext1.ext1|paired_diff_calibrated|audioseal_base|payload16|chatterbox|P3\endcsname{0.0}
\expandafter\def\csname cvd@ext1.ext1|paired_diff_calibrated|audioseal_base|payload16|chatterbox|P3\endcsname{300}
\expandafter\def\csname cv@ext1.ext1|paired_diff_calibrated|audioseal_base|payload16|chatterbox|P3+A\endcsname{0.0}
\expandafter\def\csname cvlo@ext1.ext1|paired_diff_calibrated|audioseal_base|payload16|chatterbox|P3+A\endcsname{0.0}
\expandafter\def\csname cvhi@ext1.ext1|paired_diff_calibrated|audioseal_base|payload16|chatterbox|P3+A\endcsname{0.0}
\expandafter\def\csname cvd@ext1.ext1|paired_diff_calibrated|audioseal_base|payload16|chatterbox|P3+A\endcsname{300}
\expandafter\def\csname cv@ext1.ext1|paired_diff_calibrated|audioseal_base|payload16|chatterbox|P4a\endcsname{0.0}
\expandafter\def\csname cvlo@ext1.ext1|paired_diff_calibrated|audioseal_base|payload16|chatterbox|P4a\endcsname{0.0}
\expandafter\def\csname cvhi@ext1.ext1|paired_diff_calibrated|audioseal_base|payload16|chatterbox|P4a\endcsname{0.0}
\expandafter\def\csname cvd@ext1.ext1|paired_diff_calibrated|audioseal_base|payload16|chatterbox|P4a\endcsname{300}
\expandafter\def\csname cv@ext1.ext1|paired_diff_calibrated|audioseal_base|payload16|chatterbox|P4a+A\endcsname{0.0}
\expandafter\def\csname cvlo@ext1.ext1|paired_diff_calibrated|audioseal_base|payload16|chatterbox|P4a+A\endcsname{0.0}
\expandafter\def\csname cvhi@ext1.ext1|paired_diff_calibrated|audioseal_base|payload16|chatterbox|P4a+A\endcsname{0.0}
\expandafter\def\csname cvd@ext1.ext1|paired_diff_calibrated|audioseal_base|payload16|chatterbox|P4a+A\endcsname{300}
\expandafter\def\csname cv@ext1.ext1|paired_diff_calibrated|audioseal_base|payload16|cosyvoice2|C0\endcsname{0.0}
\expandafter\def\csname cvlo@ext1.ext1|paired_diff_calibrated|audioseal_base|payload16|cosyvoice2|C0\endcsname{0.0}
\expandafter\def\csname cvhi@ext1.ext1|paired_diff_calibrated|audioseal_base|payload16|cosyvoice2|C0\endcsname{0.0}
\expandafter\def\csname cvd@ext1.ext1|paired_diff_calibrated|audioseal_base|payload16|cosyvoice2|C0\endcsname{300}
\expandafter\def\csname cv@ext1.ext1|paired_diff_calibrated|audioseal_base|payload16|cosyvoice2|P1\endcsname{0.7}
\expandafter\def\csname cvlo@ext1.ext1|paired_diff_calibrated|audioseal_base|payload16|cosyvoice2|P1\endcsname{0.0}
\expandafter\def\csname cvhi@ext1.ext1|paired_diff_calibrated|audioseal_base|payload16|cosyvoice2|P1\endcsname{1.7}
\expandafter\def\csname cvd@ext1.ext1|paired_diff_calibrated|audioseal_base|payload16|cosyvoice2|P1\endcsname{300}
\expandafter\def\csname cv@ext1.ext1|paired_diff_calibrated|audioseal_base|payload16|cosyvoice2|P1+A\endcsname{0.0}
\expandafter\def\csname cvlo@ext1.ext1|paired_diff_calibrated|audioseal_base|payload16|cosyvoice2|P1+A\endcsname{0.0}
\expandafter\def\csname cvhi@ext1.ext1|paired_diff_calibrated|audioseal_base|payload16|cosyvoice2|P1+A\endcsname{0.0}
\expandafter\def\csname cvd@ext1.ext1|paired_diff_calibrated|audioseal_base|payload16|cosyvoice2|P1+A\endcsname{300}
\expandafter\def\csname cv@ext1.ext1|paired_diff_calibrated|audioseal_base|payload16|cosyvoice2|P2\endcsname{2.0}
\expandafter\def\csname cvlo@ext1.ext1|paired_diff_calibrated|audioseal_base|payload16|cosyvoice2|P2\endcsname{-0.7}
\expandafter\def\csname cvhi@ext1.ext1|paired_diff_calibrated|audioseal_base|payload16|cosyvoice2|P2\endcsname{5.0}
\expandafter\def\csname cvd@ext1.ext1|paired_diff_calibrated|audioseal_base|payload16|cosyvoice2|P2\endcsname{300}
\expandafter\def\csname cv@ext1.ext1|paired_diff_calibrated|audioseal_base|payload16|cosyvoice2|P2+A\endcsname{0.0}
\expandafter\def\csname cvlo@ext1.ext1|paired_diff_calibrated|audioseal_base|payload16|cosyvoice2|P2+A\endcsname{0.0}
\expandafter\def\csname cvhi@ext1.ext1|paired_diff_calibrated|audioseal_base|payload16|cosyvoice2|P2+A\endcsname{0.0}
\expandafter\def\csname cvd@ext1.ext1|paired_diff_calibrated|audioseal_base|payload16|cosyvoice2|P2+A\endcsname{300}
\expandafter\def\csname cv@ext1.ext1|paired_diff_calibrated|audioseal_base|payload16|cosyvoice2|P3\endcsname{0.7}
\expandafter\def\csname cvlo@ext1.ext1|paired_diff_calibrated|audioseal_base|payload16|cosyvoice2|P3\endcsname{0.0}
\expandafter\def\csname cvhi@ext1.ext1|paired_diff_calibrated|audioseal_base|payload16|cosyvoice2|P3\endcsname{1.7}
\expandafter\def\csname cvd@ext1.ext1|paired_diff_calibrated|audioseal_base|payload16|cosyvoice2|P3\endcsname{300}
\expandafter\def\csname cv@ext1.ext1|paired_diff_calibrated|audioseal_base|payload16|cosyvoice2|P3+A\endcsname{0.0}
\expandafter\def\csname cvlo@ext1.ext1|paired_diff_calibrated|audioseal_base|payload16|cosyvoice2|P3+A\endcsname{0.0}
\expandafter\def\csname cvhi@ext1.ext1|paired_diff_calibrated|audioseal_base|payload16|cosyvoice2|P3+A\endcsname{0.0}
\expandafter\def\csname cvd@ext1.ext1|paired_diff_calibrated|audioseal_base|payload16|cosyvoice2|P3+A\endcsname{300}
\expandafter\def\csname cv@ext1.ext1|paired_diff_calibrated|audioseal_base|payload16|cosyvoice2|P4a\endcsname{0.0}
\expandafter\def\csname cvlo@ext1.ext1|paired_diff_calibrated|audioseal_base|payload16|cosyvoice2|P4a\endcsname{0.0}
\expandafter\def\csname cvhi@ext1.ext1|paired_diff_calibrated|audioseal_base|payload16|cosyvoice2|P4a\endcsname{0.0}
\expandafter\def\csname cvd@ext1.ext1|paired_diff_calibrated|audioseal_base|payload16|cosyvoice2|P4a\endcsname{300}
\expandafter\def\csname cv@ext1.ext1|paired_diff_calibrated|audioseal_base|payload16|cosyvoice2|P4a+A\endcsname{0.0}
\expandafter\def\csname cvlo@ext1.ext1|paired_diff_calibrated|audioseal_base|payload16|cosyvoice2|P4a+A\endcsname{0.0}
\expandafter\def\csname cvhi@ext1.ext1|paired_diff_calibrated|audioseal_base|payload16|cosyvoice2|P4a+A\endcsname{0.0}
\expandafter\def\csname cvd@ext1.ext1|paired_diff_calibrated|audioseal_base|payload16|cosyvoice2|P4a+A\endcsname{300}
\expandafter\def\csname cv@ext1.ext1|paired_diff_calibrated|audioseal_base|payload16|f5tts|C0\endcsname{0.0}
\expandafter\def\csname cvlo@ext1.ext1|paired_diff_calibrated|audioseal_base|payload16|f5tts|C0\endcsname{0.0}
\expandafter\def\csname cvhi@ext1.ext1|paired_diff_calibrated|audioseal_base|payload16|f5tts|C0\endcsname{0.0}
\expandafter\def\csname cvd@ext1.ext1|paired_diff_calibrated|audioseal_base|payload16|f5tts|C0\endcsname{298}
\expandafter\def\csname cv@ext1.ext1|paired_diff_calibrated|audioseal_base|payload16|f5tts|P1\endcsname{0.3}
\expandafter\def\csname cvlo@ext1.ext1|paired_diff_calibrated|audioseal_base|payload16|f5tts|P1\endcsname{0.0}
\expandafter\def\csname cvhi@ext1.ext1|paired_diff_calibrated|audioseal_base|payload16|f5tts|P1\endcsname{1.0}
\expandafter\def\csname cvd@ext1.ext1|paired_diff_calibrated|audioseal_base|payload16|f5tts|P1\endcsname{298}
\expandafter\def\csname cv@ext1.ext1|paired_diff_calibrated|audioseal_base|payload16|f5tts|P1+A\endcsname{0.0}
\expandafter\def\csname cvlo@ext1.ext1|paired_diff_calibrated|audioseal_base|payload16|f5tts|P1+A\endcsname{0.0}
\expandafter\def\csname cvhi@ext1.ext1|paired_diff_calibrated|audioseal_base|payload16|f5tts|P1+A\endcsname{0.0}
\expandafter\def\csname cvd@ext1.ext1|paired_diff_calibrated|audioseal_base|payload16|f5tts|P1+A\endcsname{298}
\expandafter\def\csname cv@ext1.ext1|paired_diff_calibrated|audioseal_base|payload16|f5tts|P2\endcsname{2.0}
\expandafter\def\csname cvlo@ext1.ext1|paired_diff_calibrated|audioseal_base|payload16|f5tts|P2\endcsname{-0.7}
\expandafter\def\csname cvhi@ext1.ext1|paired_diff_calibrated|audioseal_base|payload16|f5tts|P2\endcsname{5.0}
\expandafter\def\csname cvd@ext1.ext1|paired_diff_calibrated|audioseal_base|payload16|f5tts|P2\endcsname{298}
\expandafter\def\csname cv@ext1.ext1|paired_diff_calibrated|audioseal_base|payload16|f5tts|P2+A\endcsname{0.0}
\expandafter\def\csname cvlo@ext1.ext1|paired_diff_calibrated|audioseal_base|payload16|f5tts|P2+A\endcsname{0.0}
\expandafter\def\csname cvhi@ext1.ext1|paired_diff_calibrated|audioseal_base|payload16|f5tts|P2+A\endcsname{0.0}
\expandafter\def\csname cvd@ext1.ext1|paired_diff_calibrated|audioseal_base|payload16|f5tts|P2+A\endcsname{298}
\expandafter\def\csname cv@ext1.ext1|paired_diff_calibrated|audioseal_base|payload16|f5tts|P3\endcsname{0.0}
\expandafter\def\csname cvlo@ext1.ext1|paired_diff_calibrated|audioseal_base|payload16|f5tts|P3\endcsname{0.0}
\expandafter\def\csname cvhi@ext1.ext1|paired_diff_calibrated|audioseal_base|payload16|f5tts|P3\endcsname{0.0}
\expandafter\def\csname cvd@ext1.ext1|paired_diff_calibrated|audioseal_base|payload16|f5tts|P3\endcsname{298}
\expandafter\def\csname cv@ext1.ext1|paired_diff_calibrated|audioseal_base|payload16|f5tts|P3+A\endcsname{0.0}
\expandafter\def\csname cvlo@ext1.ext1|paired_diff_calibrated|audioseal_base|payload16|f5tts|P3+A\endcsname{0.0}
\expandafter\def\csname cvhi@ext1.ext1|paired_diff_calibrated|audioseal_base|payload16|f5tts|P3+A\endcsname{0.0}
\expandafter\def\csname cvd@ext1.ext1|paired_diff_calibrated|audioseal_base|payload16|f5tts|P3+A\endcsname{298}
\expandafter\def\csname cv@ext1.ext1|paired_diff_calibrated|audioseal_base|payload16|f5tts|P4a\endcsname{0.0}
\expandafter\def\csname cvlo@ext1.ext1|paired_diff_calibrated|audioseal_base|payload16|f5tts|P4a\endcsname{0.0}
\expandafter\def\csname cvhi@ext1.ext1|paired_diff_calibrated|audioseal_base|payload16|f5tts|P4a\endcsname{0.0}
\expandafter\def\csname cvd@ext1.ext1|paired_diff_calibrated|audioseal_base|payload16|f5tts|P4a\endcsname{298}
\expandafter\def\csname cv@ext1.ext1|paired_diff_calibrated|audioseal_base|payload16|f5tts|P4a+A\endcsname{0.0}
\expandafter\def\csname cvlo@ext1.ext1|paired_diff_calibrated|audioseal_base|payload16|f5tts|P4a+A\endcsname{0.0}
\expandafter\def\csname cvhi@ext1.ext1|paired_diff_calibrated|audioseal_base|payload16|f5tts|P4a+A\endcsname{0.0}
\expandafter\def\csname cvd@ext1.ext1|paired_diff_calibrated|audioseal_base|payload16|f5tts|P4a+A\endcsname{298}
\expandafter\def\csname cv@ext1.ext1|paired_diff_calibrated|audioseal_base|presence|chatterbox|C0\endcsname{0.0}
\expandafter\def\csname cvlo@ext1.ext1|paired_diff_calibrated|audioseal_base|presence|chatterbox|C0\endcsname{0.0}
\expandafter\def\csname cvhi@ext1.ext1|paired_diff_calibrated|audioseal_base|presence|chatterbox|C0\endcsname{0.0}
\expandafter\def\csname cvd@ext1.ext1|paired_diff_calibrated|audioseal_base|presence|chatterbox|C0\endcsname{300}
\expandafter\def\csname cv@ext1.ext1|paired_diff_calibrated|audioseal_base|presence|chatterbox|P1\endcsname{8.3}
\expandafter\def\csname cvlo@ext1.ext1|paired_diff_calibrated|audioseal_base|presence|chatterbox|P1\endcsname{0.3}
\expandafter\def\csname cvhi@ext1.ext1|paired_diff_calibrated|audioseal_base|presence|chatterbox|P1\endcsname{16.9}
\expandafter\def\csname cvd@ext1.ext1|paired_diff_calibrated|audioseal_base|presence|chatterbox|P1\endcsname{300}
\expandafter\def\csname cv@ext1.ext1|paired_diff_calibrated|audioseal_base|presence|chatterbox|P1+A\endcsname{1.0}
\expandafter\def\csname cvlo@ext1.ext1|paired_diff_calibrated|audioseal_base|presence|chatterbox|P1+A\endcsname{-1.4}
\expandafter\def\csname cvhi@ext1.ext1|paired_diff_calibrated|audioseal_base|presence|chatterbox|P1+A\endcsname{3.7}
\expandafter\def\csname cvd@ext1.ext1|paired_diff_calibrated|audioseal_base|presence|chatterbox|P1+A\endcsname{300}
\expandafter\def\csname cv@ext1.ext1|paired_diff_calibrated|audioseal_base|presence|chatterbox|P2\endcsname{2.0}
\expandafter\def\csname cvlo@ext1.ext1|paired_diff_calibrated|audioseal_base|presence|chatterbox|P2\endcsname{0.0}
\expandafter\def\csname cvhi@ext1.ext1|paired_diff_calibrated|audioseal_base|presence|chatterbox|P2\endcsname{4.3}
\expandafter\def\csname cvd@ext1.ext1|paired_diff_calibrated|audioseal_base|presence|chatterbox|P2\endcsname{300}
\expandafter\def\csname cv@ext1.ext1|paired_diff_calibrated|audioseal_base|presence|chatterbox|P2+A\endcsname{-1.3}
\expandafter\def\csname cvlo@ext1.ext1|paired_diff_calibrated|audioseal_base|presence|chatterbox|P2+A\endcsname{-3.7}
\expandafter\def\csname cvhi@ext1.ext1|paired_diff_calibrated|audioseal_base|presence|chatterbox|P2+A\endcsname{0.7}
\expandafter\def\csname cvd@ext1.ext1|paired_diff_calibrated|audioseal_base|presence|chatterbox|P2+A\endcsname{300}
\expandafter\def\csname cv@ext1.ext1|paired_diff_calibrated|audioseal_base|presence|chatterbox|P3\endcsname{7.0}
\expandafter\def\csname cvlo@ext1.ext1|paired_diff_calibrated|audioseal_base|presence|chatterbox|P3\endcsname{0.7}
\expandafter\def\csname cvhi@ext1.ext1|paired_diff_calibrated|audioseal_base|presence|chatterbox|P3\endcsname{13.4}
\expandafter\def\csname cvd@ext1.ext1|paired_diff_calibrated|audioseal_base|presence|chatterbox|P3\endcsname{300}
\expandafter\def\csname cv@ext1.ext1|paired_diff_calibrated|audioseal_base|presence|chatterbox|P3+A\endcsname{1.7}
\expandafter\def\csname cvlo@ext1.ext1|paired_diff_calibrated|audioseal_base|presence|chatterbox|P3+A\endcsname{-0.3}
\expandafter\def\csname cvhi@ext1.ext1|paired_diff_calibrated|audioseal_base|presence|chatterbox|P3+A\endcsname{3.7}
\expandafter\def\csname cvd@ext1.ext1|paired_diff_calibrated|audioseal_base|presence|chatterbox|P3+A\endcsname{300}
\expandafter\def\csname cv@ext1.ext1|paired_diff_calibrated|audioseal_base|presence|chatterbox|P4a\endcsname{3.0}
\expandafter\def\csname cvlo@ext1.ext1|paired_diff_calibrated|audioseal_base|presence|chatterbox|P4a\endcsname{-0.7}
\expandafter\def\csname cvhi@ext1.ext1|paired_diff_calibrated|audioseal_base|presence|chatterbox|P4a\endcsname{6.7}
\expandafter\def\csname cvd@ext1.ext1|paired_diff_calibrated|audioseal_base|presence|chatterbox|P4a\endcsname{300}
\expandafter\def\csname cv@ext1.ext1|paired_diff_calibrated|audioseal_base|presence|chatterbox|P4a+A\endcsname{0.0}
\expandafter\def\csname cvlo@ext1.ext1|paired_diff_calibrated|audioseal_base|presence|chatterbox|P4a+A\endcsname{0.0}
\expandafter\def\csname cvhi@ext1.ext1|paired_diff_calibrated|audioseal_base|presence|chatterbox|P4a+A\endcsname{0.0}
\expandafter\def\csname cvd@ext1.ext1|paired_diff_calibrated|audioseal_base|presence|chatterbox|P4a+A\endcsname{300}
\expandafter\def\csname cv@ext1.ext1|paired_diff_calibrated|audioseal_base|presence|cosyvoice2|C0\endcsname{0.0}
\expandafter\def\csname cvlo@ext1.ext1|paired_diff_calibrated|audioseal_base|presence|cosyvoice2|C0\endcsname{0.0}
\expandafter\def\csname cvhi@ext1.ext1|paired_diff_calibrated|audioseal_base|presence|cosyvoice2|C0\endcsname{0.0}
\expandafter\def\csname cvd@ext1.ext1|paired_diff_calibrated|audioseal_base|presence|cosyvoice2|C0\endcsname{300}
\expandafter\def\csname cv@ext1.ext1|paired_diff_calibrated|audioseal_base|presence|cosyvoice2|P1\endcsname{21.7}
\expandafter\def\csname cvlo@ext1.ext1|paired_diff_calibrated|audioseal_base|presence|cosyvoice2|P1\endcsname{13.8}
\expandafter\def\csname cvhi@ext1.ext1|paired_diff_calibrated|audioseal_base|presence|cosyvoice2|P1\endcsname{29.4}
\expandafter\def\csname cvd@ext1.ext1|paired_diff_calibrated|audioseal_base|presence|cosyvoice2|P1\endcsname{300}
\expandafter\def\csname cv@ext1.ext1|paired_diff_calibrated|audioseal_base|presence|cosyvoice2|P1+A\endcsname{3.7}
\expandafter\def\csname cvlo@ext1.ext1|paired_diff_calibrated|audioseal_base|presence|cosyvoice2|P1+A\endcsname{0.7}
\expandafter\def\csname cvhi@ext1.ext1|paired_diff_calibrated|audioseal_base|presence|cosyvoice2|P1+A\endcsname{7.0}
\expandafter\def\csname cvd@ext1.ext1|paired_diff_calibrated|audioseal_base|presence|cosyvoice2|P1+A\endcsname{300}
\expandafter\def\csname cv@ext1.ext1|paired_diff_calibrated|audioseal_base|presence|cosyvoice2|P2\endcsname{2.7}
\expandafter\def\csname cvlo@ext1.ext1|paired_diff_calibrated|audioseal_base|presence|cosyvoice2|P2\endcsname{1.0}
\expandafter\def\csname cvhi@ext1.ext1|paired_diff_calibrated|audioseal_base|presence|cosyvoice2|P2\endcsname{4.7}
\expandafter\def\csname cvd@ext1.ext1|paired_diff_calibrated|audioseal_base|presence|cosyvoice2|P2\endcsname{300}
\expandafter\def\csname cv@ext1.ext1|paired_diff_calibrated|audioseal_base|presence|cosyvoice2|P2+A\endcsname{3.0}
\expandafter\def\csname cvlo@ext1.ext1|paired_diff_calibrated|audioseal_base|presence|cosyvoice2|P2+A\endcsname{-0.3}
\expandafter\def\csname cvhi@ext1.ext1|paired_diff_calibrated|audioseal_base|presence|cosyvoice2|P2+A\endcsname{6.3}
\expandafter\def\csname cvd@ext1.ext1|paired_diff_calibrated|audioseal_base|presence|cosyvoice2|P2+A\endcsname{300}
\expandafter\def\csname cv@ext1.ext1|paired_diff_calibrated|audioseal_base|presence|cosyvoice2|P3\endcsname{20.0}
\expandafter\def\csname cvlo@ext1.ext1|paired_diff_calibrated|audioseal_base|presence|cosyvoice2|P3\endcsname{12.8}
\expandafter\def\csname cvhi@ext1.ext1|paired_diff_calibrated|audioseal_base|presence|cosyvoice2|P3\endcsname{26.8}
\expandafter\def\csname cvd@ext1.ext1|paired_diff_calibrated|audioseal_base|presence|cosyvoice2|P3\endcsname{300}
\expandafter\def\csname cv@ext1.ext1|paired_diff_calibrated|audioseal_base|presence|cosyvoice2|P3+A\endcsname{3.0}
\expandafter\def\csname cvlo@ext1.ext1|paired_diff_calibrated|audioseal_base|presence|cosyvoice2|P3+A\endcsname{0.3}
\expandafter\def\csname cvhi@ext1.ext1|paired_diff_calibrated|audioseal_base|presence|cosyvoice2|P3+A\endcsname{5.7}
\expandafter\def\csname cvd@ext1.ext1|paired_diff_calibrated|audioseal_base|presence|cosyvoice2|P3+A\endcsname{300}
\expandafter\def\csname cv@ext1.ext1|paired_diff_calibrated|audioseal_base|presence|cosyvoice2|P4a\endcsname{6.0}
\expandafter\def\csname cvlo@ext1.ext1|paired_diff_calibrated|audioseal_base|presence|cosyvoice2|P4a\endcsname{2.7}
\expandafter\def\csname cvhi@ext1.ext1|paired_diff_calibrated|audioseal_base|presence|cosyvoice2|P4a\endcsname{9.4}
\expandafter\def\csname cvd@ext1.ext1|paired_diff_calibrated|audioseal_base|presence|cosyvoice2|P4a\endcsname{300}
\expandafter\def\csname cv@ext1.ext1|paired_diff_calibrated|audioseal_base|presence|cosyvoice2|P4a+A\endcsname{0.0}
\expandafter\def\csname cvlo@ext1.ext1|paired_diff_calibrated|audioseal_base|presence|cosyvoice2|P4a+A\endcsname{0.0}
\expandafter\def\csname cvhi@ext1.ext1|paired_diff_calibrated|audioseal_base|presence|cosyvoice2|P4a+A\endcsname{0.0}
\expandafter\def\csname cvd@ext1.ext1|paired_diff_calibrated|audioseal_base|presence|cosyvoice2|P4a+A\endcsname{300}
\expandafter\def\csname cv@ext1.ext1|paired_diff_calibrated|audioseal_base|presence|f5tts|C0\endcsname{0.0}
\expandafter\def\csname cvlo@ext1.ext1|paired_diff_calibrated|audioseal_base|presence|f5tts|C0\endcsname{0.0}
\expandafter\def\csname cvhi@ext1.ext1|paired_diff_calibrated|audioseal_base|presence|f5tts|C0\endcsname{0.0}
\expandafter\def\csname cvd@ext1.ext1|paired_diff_calibrated|audioseal_base|presence|f5tts|C0\endcsname{298}
\expandafter\def\csname cv@ext1.ext1|paired_diff_calibrated|audioseal_base|presence|f5tts|P1\endcsname{13.4}
\expandafter\def\csname cvlo@ext1.ext1|paired_diff_calibrated|audioseal_base|presence|f5tts|P1\endcsname{4.3}
\expandafter\def\csname cvhi@ext1.ext1|paired_diff_calibrated|audioseal_base|presence|f5tts|P1\endcsname{22.9}
\expandafter\def\csname cvd@ext1.ext1|paired_diff_calibrated|audioseal_base|presence|f5tts|P1\endcsname{298}
\expandafter\def\csname cv@ext1.ext1|paired_diff_calibrated|audioseal_base|presence|f5tts|P1+A\endcsname{5.4}
\expandafter\def\csname cvlo@ext1.ext1|paired_diff_calibrated|audioseal_base|presence|f5tts|P1+A\endcsname{2.0}
\expandafter\def\csname cvhi@ext1.ext1|paired_diff_calibrated|audioseal_base|presence|f5tts|P1+A\endcsname{8.9}
\expandafter\def\csname cvd@ext1.ext1|paired_diff_calibrated|audioseal_base|presence|f5tts|P1+A\endcsname{298}
\expandafter\def\csname cv@ext1.ext1|paired_diff_calibrated|audioseal_base|presence|f5tts|P2\endcsname{2.7}
\expandafter\def\csname cvlo@ext1.ext1|paired_diff_calibrated|audioseal_base|presence|f5tts|P2\endcsname{1.0}
\expandafter\def\csname cvhi@ext1.ext1|paired_diff_calibrated|audioseal_base|presence|f5tts|P2\endcsname{4.8}
\expandafter\def\csname cvd@ext1.ext1|paired_diff_calibrated|audioseal_base|presence|f5tts|P2\endcsname{298}
\expandafter\def\csname cv@ext1.ext1|paired_diff_calibrated|audioseal_base|presence|f5tts|P2+A\endcsname{5.7}
\expandafter\def\csname cvlo@ext1.ext1|paired_diff_calibrated|audioseal_base|presence|f5tts|P2+A\endcsname{2.3}
\expandafter\def\csname cvhi@ext1.ext1|paired_diff_calibrated|audioseal_base|presence|f5tts|P2+A\endcsname{9.1}
\expandafter\def\csname cvd@ext1.ext1|paired_diff_calibrated|audioseal_base|presence|f5tts|P2+A\endcsname{298}
\expandafter\def\csname cv@ext1.ext1|paired_diff_calibrated|audioseal_base|presence|f5tts|P3\endcsname{2.0}
\expandafter\def\csname cvlo@ext1.ext1|paired_diff_calibrated|audioseal_base|presence|f5tts|P3\endcsname{-5.7}
\expandafter\def\csname cvhi@ext1.ext1|paired_diff_calibrated|audioseal_base|presence|f5tts|P3\endcsname{9.2}
\expandafter\def\csname cvd@ext1.ext1|paired_diff_calibrated|audioseal_base|presence|f5tts|P3\endcsname{298}
\expandafter\def\csname cv@ext1.ext1|paired_diff_calibrated|audioseal_base|presence|f5tts|P3+A\endcsname{1.0}
\expandafter\def\csname cvlo@ext1.ext1|paired_diff_calibrated|audioseal_base|presence|f5tts|P3+A\endcsname{-0.7}
\expandafter\def\csname cvhi@ext1.ext1|paired_diff_calibrated|audioseal_base|presence|f5tts|P3+A\endcsname{2.7}
\expandafter\def\csname cvd@ext1.ext1|paired_diff_calibrated|audioseal_base|presence|f5tts|P3+A\endcsname{298}
\expandafter\def\csname cv@ext1.ext1|paired_diff_calibrated|audioseal_base|presence|f5tts|P4a\endcsname{1.3}
\expandafter\def\csname cvlo@ext1.ext1|paired_diff_calibrated|audioseal_base|presence|f5tts|P4a\endcsname{-2.3}
\expandafter\def\csname cvhi@ext1.ext1|paired_diff_calibrated|audioseal_base|presence|f5tts|P4a\endcsname{4.7}
\expandafter\def\csname cvd@ext1.ext1|paired_diff_calibrated|audioseal_base|presence|f5tts|P4a\endcsname{298}
\expandafter\def\csname cv@ext1.ext1|paired_diff_calibrated|audioseal_base|presence|f5tts|P4a+A\endcsname{0.0}
\expandafter\def\csname cvlo@ext1.ext1|paired_diff_calibrated|audioseal_base|presence|f5tts|P4a+A\endcsname{0.0}
\expandafter\def\csname cvhi@ext1.ext1|paired_diff_calibrated|audioseal_base|presence|f5tts|P4a+A\endcsname{0.0}
\expandafter\def\csname cvd@ext1.ext1|paired_diff_calibrated|audioseal_base|presence|f5tts|P4a+A\endcsname{298}
\expandafter\def\csname cv@ext1.ext1|paired_diff_calibrated|audioseal_streaming_a0.5|payload16|chatterbox|C0\endcsname{0.0}
\expandafter\def\csname cvlo@ext1.ext1|paired_diff_calibrated|audioseal_streaming_a0.5|payload16|chatterbox|C0\endcsname{0.0}
\expandafter\def\csname cvhi@ext1.ext1|paired_diff_calibrated|audioseal_streaming_a0.5|payload16|chatterbox|C0\endcsname{0.0}
\expandafter\def\csname cvd@ext1.ext1|paired_diff_calibrated|audioseal_streaming_a0.5|payload16|chatterbox|C0\endcsname{300}
\expandafter\def\csname cv@ext1.ext1|paired_diff_calibrated|audioseal_streaming_a0.5|payload16|chatterbox|P1\endcsname{0.0}
\expandafter\def\csname cvlo@ext1.ext1|paired_diff_calibrated|audioseal_streaming_a0.5|payload16|chatterbox|P1\endcsname{0.0}
\expandafter\def\csname cvhi@ext1.ext1|paired_diff_calibrated|audioseal_streaming_a0.5|payload16|chatterbox|P1\endcsname{0.0}
\expandafter\def\csname cvd@ext1.ext1|paired_diff_calibrated|audioseal_streaming_a0.5|payload16|chatterbox|P1\endcsname{300}
\expandafter\def\csname cv@ext1.ext1|paired_diff_calibrated|audioseal_streaming_a0.5|payload16|chatterbox|P1+A\endcsname{0.0}
\expandafter\def\csname cvlo@ext1.ext1|paired_diff_calibrated|audioseal_streaming_a0.5|payload16|chatterbox|P1+A\endcsname{0.0}
\expandafter\def\csname cvhi@ext1.ext1|paired_diff_calibrated|audioseal_streaming_a0.5|payload16|chatterbox|P1+A\endcsname{0.0}
\expandafter\def\csname cvd@ext1.ext1|paired_diff_calibrated|audioseal_streaming_a0.5|payload16|chatterbox|P1+A\endcsname{300}
\expandafter\def\csname cv@ext1.ext1|paired_diff_calibrated|audioseal_streaming_a0.5|payload16|chatterbox|P2\endcsname{26.0}
\expandafter\def\csname cvlo@ext1.ext1|paired_diff_calibrated|audioseal_streaming_a0.5|payload16|chatterbox|P2\endcsname{19.8}
\expandafter\def\csname cvhi@ext1.ext1|paired_diff_calibrated|audioseal_streaming_a0.5|payload16|chatterbox|P2\endcsname{32.1}
\expandafter\def\csname cvd@ext1.ext1|paired_diff_calibrated|audioseal_streaming_a0.5|payload16|chatterbox|P2\endcsname{300}
\expandafter\def\csname cv@ext1.ext1|paired_diff_calibrated|audioseal_streaming_a0.5|payload16|chatterbox|P2+A\endcsname{0.0}
\expandafter\def\csname cvlo@ext1.ext1|paired_diff_calibrated|audioseal_streaming_a0.5|payload16|chatterbox|P2+A\endcsname{0.0}
\expandafter\def\csname cvhi@ext1.ext1|paired_diff_calibrated|audioseal_streaming_a0.5|payload16|chatterbox|P2+A\endcsname{0.0}
\expandafter\def\csname cvd@ext1.ext1|paired_diff_calibrated|audioseal_streaming_a0.5|payload16|chatterbox|P2+A\endcsname{300}
\expandafter\def\csname cv@ext1.ext1|paired_diff_calibrated|audioseal_streaming_a0.5|payload16|chatterbox|P3\endcsname{0.0}
\expandafter\def\csname cvlo@ext1.ext1|paired_diff_calibrated|audioseal_streaming_a0.5|payload16|chatterbox|P3\endcsname{0.0}
\expandafter\def\csname cvhi@ext1.ext1|paired_diff_calibrated|audioseal_streaming_a0.5|payload16|chatterbox|P3\endcsname{0.0}
\expandafter\def\csname cvd@ext1.ext1|paired_diff_calibrated|audioseal_streaming_a0.5|payload16|chatterbox|P3\endcsname{300}
\expandafter\def\csname cv@ext1.ext1|paired_diff_calibrated|audioseal_streaming_a0.5|payload16|chatterbox|P3+A\endcsname{0.0}
\expandafter\def\csname cvlo@ext1.ext1|paired_diff_calibrated|audioseal_streaming_a0.5|payload16|chatterbox|P3+A\endcsname{0.0}
\expandafter\def\csname cvhi@ext1.ext1|paired_diff_calibrated|audioseal_streaming_a0.5|payload16|chatterbox|P3+A\endcsname{0.0}
\expandafter\def\csname cvd@ext1.ext1|paired_diff_calibrated|audioseal_streaming_a0.5|payload16|chatterbox|P3+A\endcsname{300}
\expandafter\def\csname cv@ext1.ext1|paired_diff_calibrated|audioseal_streaming_a0.5|payload16|chatterbox|P4a\endcsname{0.0}
\expandafter\def\csname cvlo@ext1.ext1|paired_diff_calibrated|audioseal_streaming_a0.5|payload16|chatterbox|P4a\endcsname{0.0}
\expandafter\def\csname cvhi@ext1.ext1|paired_diff_calibrated|audioseal_streaming_a0.5|payload16|chatterbox|P4a\endcsname{0.0}
\expandafter\def\csname cvd@ext1.ext1|paired_diff_calibrated|audioseal_streaming_a0.5|payload16|chatterbox|P4a\endcsname{300}
\expandafter\def\csname cv@ext1.ext1|paired_diff_calibrated|audioseal_streaming_a0.5|payload16|chatterbox|P4a+A\endcsname{0.0}
\expandafter\def\csname cvlo@ext1.ext1|paired_diff_calibrated|audioseal_streaming_a0.5|payload16|chatterbox|P4a+A\endcsname{0.0}
\expandafter\def\csname cvhi@ext1.ext1|paired_diff_calibrated|audioseal_streaming_a0.5|payload16|chatterbox|P4a+A\endcsname{0.0}
\expandafter\def\csname cvd@ext1.ext1|paired_diff_calibrated|audioseal_streaming_a0.5|payload16|chatterbox|P4a+A\endcsname{300}
\expandafter\def\csname cv@ext1.ext1|paired_diff_calibrated|audioseal_streaming_a0.5|payload16|cosyvoice2|C0\endcsname{0.0}
\expandafter\def\csname cvlo@ext1.ext1|paired_diff_calibrated|audioseal_streaming_a0.5|payload16|cosyvoice2|C0\endcsname{0.0}
\expandafter\def\csname cvhi@ext1.ext1|paired_diff_calibrated|audioseal_streaming_a0.5|payload16|cosyvoice2|C0\endcsname{0.0}
\expandafter\def\csname cvd@ext1.ext1|paired_diff_calibrated|audioseal_streaming_a0.5|payload16|cosyvoice2|C0\endcsname{300}
\expandafter\def\csname cv@ext1.ext1|paired_diff_calibrated|audioseal_streaming_a0.5|payload16|cosyvoice2|P1\endcsname{0.0}
\expandafter\def\csname cvlo@ext1.ext1|paired_diff_calibrated|audioseal_streaming_a0.5|payload16|cosyvoice2|P1\endcsname{0.0}
\expandafter\def\csname cvhi@ext1.ext1|paired_diff_calibrated|audioseal_streaming_a0.5|payload16|cosyvoice2|P1\endcsname{0.0}
\expandafter\def\csname cvd@ext1.ext1|paired_diff_calibrated|audioseal_streaming_a0.5|payload16|cosyvoice2|P1\endcsname{300}
\expandafter\def\csname cv@ext1.ext1|paired_diff_calibrated|audioseal_streaming_a0.5|payload16|cosyvoice2|P1+A\endcsname{0.0}
\expandafter\def\csname cvlo@ext1.ext1|paired_diff_calibrated|audioseal_streaming_a0.5|payload16|cosyvoice2|P1+A\endcsname{0.0}
\expandafter\def\csname cvhi@ext1.ext1|paired_diff_calibrated|audioseal_streaming_a0.5|payload16|cosyvoice2|P1+A\endcsname{0.0}
\expandafter\def\csname cvd@ext1.ext1|paired_diff_calibrated|audioseal_streaming_a0.5|payload16|cosyvoice2|P1+A\endcsname{300}
\expandafter\def\csname cv@ext1.ext1|paired_diff_calibrated|audioseal_streaming_a0.5|payload16|cosyvoice2|P2\endcsname{33.0}
\expandafter\def\csname cvlo@ext1.ext1|paired_diff_calibrated|audioseal_streaming_a0.5|payload16|cosyvoice2|P2\endcsname{27.1}
\expandafter\def\csname cvhi@ext1.ext1|paired_diff_calibrated|audioseal_streaming_a0.5|payload16|cosyvoice2|P2\endcsname{38.7}
\expandafter\def\csname cvd@ext1.ext1|paired_diff_calibrated|audioseal_streaming_a0.5|payload16|cosyvoice2|P2\endcsname{300}
\expandafter\def\csname cv@ext1.ext1|paired_diff_calibrated|audioseal_streaming_a0.5|payload16|cosyvoice2|P2+A\endcsname{0.0}
\expandafter\def\csname cvlo@ext1.ext1|paired_diff_calibrated|audioseal_streaming_a0.5|payload16|cosyvoice2|P2+A\endcsname{0.0}
\expandafter\def\csname cvhi@ext1.ext1|paired_diff_calibrated|audioseal_streaming_a0.5|payload16|cosyvoice2|P2+A\endcsname{0.0}
\expandafter\def\csname cvd@ext1.ext1|paired_diff_calibrated|audioseal_streaming_a0.5|payload16|cosyvoice2|P2+A\endcsname{300}
\expandafter\def\csname cv@ext1.ext1|paired_diff_calibrated|audioseal_streaming_a0.5|payload16|cosyvoice2|P3\endcsname{0.0}
\expandafter\def\csname cvlo@ext1.ext1|paired_diff_calibrated|audioseal_streaming_a0.5|payload16|cosyvoice2|P3\endcsname{0.0}
\expandafter\def\csname cvhi@ext1.ext1|paired_diff_calibrated|audioseal_streaming_a0.5|payload16|cosyvoice2|P3\endcsname{0.0}
\expandafter\def\csname cvd@ext1.ext1|paired_diff_calibrated|audioseal_streaming_a0.5|payload16|cosyvoice2|P3\endcsname{300}
\expandafter\def\csname cv@ext1.ext1|paired_diff_calibrated|audioseal_streaming_a0.5|payload16|cosyvoice2|P3+A\endcsname{0.0}
\expandafter\def\csname cvlo@ext1.ext1|paired_diff_calibrated|audioseal_streaming_a0.5|payload16|cosyvoice2|P3+A\endcsname{0.0}
\expandafter\def\csname cvhi@ext1.ext1|paired_diff_calibrated|audioseal_streaming_a0.5|payload16|cosyvoice2|P3+A\endcsname{0.0}
\expandafter\def\csname cvd@ext1.ext1|paired_diff_calibrated|audioseal_streaming_a0.5|payload16|cosyvoice2|P3+A\endcsname{300}
\expandafter\def\csname cv@ext1.ext1|paired_diff_calibrated|audioseal_streaming_a0.5|payload16|cosyvoice2|P4a\endcsname{0.0}
\expandafter\def\csname cvlo@ext1.ext1|paired_diff_calibrated|audioseal_streaming_a0.5|payload16|cosyvoice2|P4a\endcsname{0.0}
\expandafter\def\csname cvhi@ext1.ext1|paired_diff_calibrated|audioseal_streaming_a0.5|payload16|cosyvoice2|P4a\endcsname{0.0}
\expandafter\def\csname cvd@ext1.ext1|paired_diff_calibrated|audioseal_streaming_a0.5|payload16|cosyvoice2|P4a\endcsname{300}
\expandafter\def\csname cv@ext1.ext1|paired_diff_calibrated|audioseal_streaming_a0.5|payload16|cosyvoice2|P4a+A\endcsname{0.0}
\expandafter\def\csname cvlo@ext1.ext1|paired_diff_calibrated|audioseal_streaming_a0.5|payload16|cosyvoice2|P4a+A\endcsname{0.0}
\expandafter\def\csname cvhi@ext1.ext1|paired_diff_calibrated|audioseal_streaming_a0.5|payload16|cosyvoice2|P4a+A\endcsname{0.0}
\expandafter\def\csname cvd@ext1.ext1|paired_diff_calibrated|audioseal_streaming_a0.5|payload16|cosyvoice2|P4a+A\endcsname{300}
\expandafter\def\csname cv@ext1.ext1|paired_diff_calibrated|audioseal_streaming_a0.5|payload16|f5tts|C0\endcsname{0.0}
\expandafter\def\csname cvlo@ext1.ext1|paired_diff_calibrated|audioseal_streaming_a0.5|payload16|f5tts|C0\endcsname{0.0}
\expandafter\def\csname cvhi@ext1.ext1|paired_diff_calibrated|audioseal_streaming_a0.5|payload16|f5tts|C0\endcsname{0.0}
\expandafter\def\csname cvd@ext1.ext1|paired_diff_calibrated|audioseal_streaming_a0.5|payload16|f5tts|C0\endcsname{298}
\expandafter\def\csname cv@ext1.ext1|paired_diff_calibrated|audioseal_streaming_a0.5|payload16|f5tts|P1\endcsname{0.0}
\expandafter\def\csname cvlo@ext1.ext1|paired_diff_calibrated|audioseal_streaming_a0.5|payload16|f5tts|P1\endcsname{0.0}
\expandafter\def\csname cvhi@ext1.ext1|paired_diff_calibrated|audioseal_streaming_a0.5|payload16|f5tts|P1\endcsname{0.0}
\expandafter\def\csname cvd@ext1.ext1|paired_diff_calibrated|audioseal_streaming_a0.5|payload16|f5tts|P1\endcsname{298}
\expandafter\def\csname cv@ext1.ext1|paired_diff_calibrated|audioseal_streaming_a0.5|payload16|f5tts|P1+A\endcsname{0.0}
\expandafter\def\csname cvlo@ext1.ext1|paired_diff_calibrated|audioseal_streaming_a0.5|payload16|f5tts|P1+A\endcsname{0.0}
\expandafter\def\csname cvhi@ext1.ext1|paired_diff_calibrated|audioseal_streaming_a0.5|payload16|f5tts|P1+A\endcsname{0.0}
\expandafter\def\csname cvd@ext1.ext1|paired_diff_calibrated|audioseal_streaming_a0.5|payload16|f5tts|P1+A\endcsname{298}
\expandafter\def\csname cv@ext1.ext1|paired_diff_calibrated|audioseal_streaming_a0.5|payload16|f5tts|P2\endcsname{20.8}
\expandafter\def\csname cvlo@ext1.ext1|paired_diff_calibrated|audioseal_streaming_a0.5|payload16|f5tts|P2\endcsname{15.2}
\expandafter\def\csname cvhi@ext1.ext1|paired_diff_calibrated|audioseal_streaming_a0.5|payload16|f5tts|P2\endcsname{27.2}
\expandafter\def\csname cvd@ext1.ext1|paired_diff_calibrated|audioseal_streaming_a0.5|payload16|f5tts|P2\endcsname{298}
\expandafter\def\csname cv@ext1.ext1|paired_diff_calibrated|audioseal_streaming_a0.5|payload16|f5tts|P2+A\endcsname{0.0}
\expandafter\def\csname cvlo@ext1.ext1|paired_diff_calibrated|audioseal_streaming_a0.5|payload16|f5tts|P2+A\endcsname{0.0}
\expandafter\def\csname cvhi@ext1.ext1|paired_diff_calibrated|audioseal_streaming_a0.5|payload16|f5tts|P2+A\endcsname{0.0}
\expandafter\def\csname cvd@ext1.ext1|paired_diff_calibrated|audioseal_streaming_a0.5|payload16|f5tts|P2+A\endcsname{298}
\expandafter\def\csname cv@ext1.ext1|paired_diff_calibrated|audioseal_streaming_a0.5|payload16|f5tts|P3\endcsname{0.0}
\expandafter\def\csname cvlo@ext1.ext1|paired_diff_calibrated|audioseal_streaming_a0.5|payload16|f5tts|P3\endcsname{0.0}
\expandafter\def\csname cvhi@ext1.ext1|paired_diff_calibrated|audioseal_streaming_a0.5|payload16|f5tts|P3\endcsname{0.0}
\expandafter\def\csname cvd@ext1.ext1|paired_diff_calibrated|audioseal_streaming_a0.5|payload16|f5tts|P3\endcsname{298}
\expandafter\def\csname cv@ext1.ext1|paired_diff_calibrated|audioseal_streaming_a0.5|payload16|f5tts|P3+A\endcsname{0.0}
\expandafter\def\csname cvlo@ext1.ext1|paired_diff_calibrated|audioseal_streaming_a0.5|payload16|f5tts|P3+A\endcsname{0.0}
\expandafter\def\csname cvhi@ext1.ext1|paired_diff_calibrated|audioseal_streaming_a0.5|payload16|f5tts|P3+A\endcsname{0.0}
\expandafter\def\csname cvd@ext1.ext1|paired_diff_calibrated|audioseal_streaming_a0.5|payload16|f5tts|P3+A\endcsname{298}
\expandafter\def\csname cv@ext1.ext1|paired_diff_calibrated|audioseal_streaming_a0.5|payload16|f5tts|P4a\endcsname{0.0}
\expandafter\def\csname cvlo@ext1.ext1|paired_diff_calibrated|audioseal_streaming_a0.5|payload16|f5tts|P4a\endcsname{0.0}
\expandafter\def\csname cvhi@ext1.ext1|paired_diff_calibrated|audioseal_streaming_a0.5|payload16|f5tts|P4a\endcsname{0.0}
\expandafter\def\csname cvd@ext1.ext1|paired_diff_calibrated|audioseal_streaming_a0.5|payload16|f5tts|P4a\endcsname{298}
\expandafter\def\csname cv@ext1.ext1|paired_diff_calibrated|audioseal_streaming_a0.5|payload16|f5tts|P4a+A\endcsname{0.0}
\expandafter\def\csname cvlo@ext1.ext1|paired_diff_calibrated|audioseal_streaming_a0.5|payload16|f5tts|P4a+A\endcsname{0.0}
\expandafter\def\csname cvhi@ext1.ext1|paired_diff_calibrated|audioseal_streaming_a0.5|payload16|f5tts|P4a+A\endcsname{0.0}
\expandafter\def\csname cvd@ext1.ext1|paired_diff_calibrated|audioseal_streaming_a0.5|payload16|f5tts|P4a+A\endcsname{298}
\expandafter\def\csname cv@ext1.ext1|paired_diff_calibrated|audioseal_streaming_a0.5|presence|chatterbox|C0\endcsname{0.0}
\expandafter\def\csname cvlo@ext1.ext1|paired_diff_calibrated|audioseal_streaming_a0.5|presence|chatterbox|C0\endcsname{0.0}
\expandafter\def\csname cvhi@ext1.ext1|paired_diff_calibrated|audioseal_streaming_a0.5|presence|chatterbox|C0\endcsname{0.0}
\expandafter\def\csname cvd@ext1.ext1|paired_diff_calibrated|audioseal_streaming_a0.5|presence|chatterbox|C0\endcsname{300}
\expandafter\def\csname cv@ext1.ext1|paired_diff_calibrated|audioseal_streaming_a0.5|presence|chatterbox|P1\endcsname{0.0}
\expandafter\def\csname cvlo@ext1.ext1|paired_diff_calibrated|audioseal_streaming_a0.5|presence|chatterbox|P1\endcsname{0.0}
\expandafter\def\csname cvhi@ext1.ext1|paired_diff_calibrated|audioseal_streaming_a0.5|presence|chatterbox|P1\endcsname{0.0}
\expandafter\def\csname cvd@ext1.ext1|paired_diff_calibrated|audioseal_streaming_a0.5|presence|chatterbox|P1\endcsname{300}
\expandafter\def\csname cv@ext1.ext1|paired_diff_calibrated|audioseal_streaming_a0.5|presence|chatterbox|P1+A\endcsname{0.0}
\expandafter\def\csname cvlo@ext1.ext1|paired_diff_calibrated|audioseal_streaming_a0.5|presence|chatterbox|P1+A\endcsname{-1.0}
\expandafter\def\csname cvhi@ext1.ext1|paired_diff_calibrated|audioseal_streaming_a0.5|presence|chatterbox|P1+A\endcsname{1.0}
\expandafter\def\csname cvd@ext1.ext1|paired_diff_calibrated|audioseal_streaming_a0.5|presence|chatterbox|P1+A\endcsname{300}
\expandafter\def\csname cv@ext1.ext1|paired_diff_calibrated|audioseal_streaming_a0.5|presence|chatterbox|P2\endcsname{67.3}
\expandafter\def\csname cvlo@ext1.ext1|paired_diff_calibrated|audioseal_streaming_a0.5|presence|chatterbox|P2\endcsname{60.0}
\expandafter\def\csname cvhi@ext1.ext1|paired_diff_calibrated|audioseal_streaming_a0.5|presence|chatterbox|P2\endcsname{73.8}
\expandafter\def\csname cvd@ext1.ext1|paired_diff_calibrated|audioseal_streaming_a0.5|presence|chatterbox|P2\endcsname{300}
\expandafter\def\csname cv@ext1.ext1|paired_diff_calibrated|audioseal_streaming_a0.5|presence|chatterbox|P2+A\endcsname{0.0}
\expandafter\def\csname cvlo@ext1.ext1|paired_diff_calibrated|audioseal_streaming_a0.5|presence|chatterbox|P2+A\endcsname{0.0}
\expandafter\def\csname cvhi@ext1.ext1|paired_diff_calibrated|audioseal_streaming_a0.5|presence|chatterbox|P2+A\endcsname{0.0}
\expandafter\def\csname cvd@ext1.ext1|paired_diff_calibrated|audioseal_streaming_a0.5|presence|chatterbox|P2+A\endcsname{300}
\expandafter\def\csname cv@ext1.ext1|paired_diff_calibrated|audioseal_streaming_a0.5|presence|chatterbox|P3\endcsname{0.0}
\expandafter\def\csname cvlo@ext1.ext1|paired_diff_calibrated|audioseal_streaming_a0.5|presence|chatterbox|P3\endcsname{0.0}
\expandafter\def\csname cvhi@ext1.ext1|paired_diff_calibrated|audioseal_streaming_a0.5|presence|chatterbox|P3\endcsname{0.0}
\expandafter\def\csname cvd@ext1.ext1|paired_diff_calibrated|audioseal_streaming_a0.5|presence|chatterbox|P3\endcsname{300}
\expandafter\def\csname cv@ext1.ext1|paired_diff_calibrated|audioseal_streaming_a0.5|presence|chatterbox|P3+A\endcsname{0.0}
\expandafter\def\csname cvlo@ext1.ext1|paired_diff_calibrated|audioseal_streaming_a0.5|presence|chatterbox|P3+A\endcsname{0.0}
\expandafter\def\csname cvhi@ext1.ext1|paired_diff_calibrated|audioseal_streaming_a0.5|presence|chatterbox|P3+A\endcsname{0.0}
\expandafter\def\csname cvd@ext1.ext1|paired_diff_calibrated|audioseal_streaming_a0.5|presence|chatterbox|P3+A\endcsname{300}
\expandafter\def\csname cv@ext1.ext1|paired_diff_calibrated|audioseal_streaming_a0.5|presence|chatterbox|P4a\endcsname{0.0}
\expandafter\def\csname cvlo@ext1.ext1|paired_diff_calibrated|audioseal_streaming_a0.5|presence|chatterbox|P4a\endcsname{0.0}
\expandafter\def\csname cvhi@ext1.ext1|paired_diff_calibrated|audioseal_streaming_a0.5|presence|chatterbox|P4a\endcsname{0.0}
\expandafter\def\csname cvd@ext1.ext1|paired_diff_calibrated|audioseal_streaming_a0.5|presence|chatterbox|P4a\endcsname{300}
\expandafter\def\csname cv@ext1.ext1|paired_diff_calibrated|audioseal_streaming_a0.5|presence|chatterbox|P4a+A\endcsname{-0.3}
\expandafter\def\csname cvlo@ext1.ext1|paired_diff_calibrated|audioseal_streaming_a0.5|presence|chatterbox|P4a+A\endcsname{-1.0}
\expandafter\def\csname cvhi@ext1.ext1|paired_diff_calibrated|audioseal_streaming_a0.5|presence|chatterbox|P4a+A\endcsname{0.0}
\expandafter\def\csname cvd@ext1.ext1|paired_diff_calibrated|audioseal_streaming_a0.5|presence|chatterbox|P4a+A\endcsname{300}
\expandafter\def\csname cv@ext1.ext1|paired_diff_calibrated|audioseal_streaming_a0.5|presence|cosyvoice2|C0\endcsname{0.0}
\expandafter\def\csname cvlo@ext1.ext1|paired_diff_calibrated|audioseal_streaming_a0.5|presence|cosyvoice2|C0\endcsname{0.0}
\expandafter\def\csname cvhi@ext1.ext1|paired_diff_calibrated|audioseal_streaming_a0.5|presence|cosyvoice2|C0\endcsname{0.0}
\expandafter\def\csname cvd@ext1.ext1|paired_diff_calibrated|audioseal_streaming_a0.5|presence|cosyvoice2|C0\endcsname{300}
\expandafter\def\csname cv@ext1.ext1|paired_diff_calibrated|audioseal_streaming_a0.5|presence|cosyvoice2|P1\endcsname{0.0}
\expandafter\def\csname cvlo@ext1.ext1|paired_diff_calibrated|audioseal_streaming_a0.5|presence|cosyvoice2|P1\endcsname{0.0}
\expandafter\def\csname cvhi@ext1.ext1|paired_diff_calibrated|audioseal_streaming_a0.5|presence|cosyvoice2|P1\endcsname{0.0}
\expandafter\def\csname cvd@ext1.ext1|paired_diff_calibrated|audioseal_streaming_a0.5|presence|cosyvoice2|P1\endcsname{300}
\expandafter\def\csname cv@ext1.ext1|paired_diff_calibrated|audioseal_streaming_a0.5|presence|cosyvoice2|P1+A\endcsname{0.0}
\expandafter\def\csname cvlo@ext1.ext1|paired_diff_calibrated|audioseal_streaming_a0.5|presence|cosyvoice2|P1+A\endcsname{-1.0}
\expandafter\def\csname cvhi@ext1.ext1|paired_diff_calibrated|audioseal_streaming_a0.5|presence|cosyvoice2|P1+A\endcsname{1.0}
\expandafter\def\csname cvd@ext1.ext1|paired_diff_calibrated|audioseal_streaming_a0.5|presence|cosyvoice2|P1+A\endcsname{300}
\expandafter\def\csname cv@ext1.ext1|paired_diff_calibrated|audioseal_streaming_a0.5|presence|cosyvoice2|P2\endcsname{71.7}
\expandafter\def\csname cvlo@ext1.ext1|paired_diff_calibrated|audioseal_streaming_a0.5|presence|cosyvoice2|P2\endcsname{64.9}
\expandafter\def\csname cvhi@ext1.ext1|paired_diff_calibrated|audioseal_streaming_a0.5|presence|cosyvoice2|P2\endcsname{78.0}
\expandafter\def\csname cvd@ext1.ext1|paired_diff_calibrated|audioseal_streaming_a0.5|presence|cosyvoice2|P2\endcsname{300}
\expandafter\def\csname cv@ext1.ext1|paired_diff_calibrated|audioseal_streaming_a0.5|presence|cosyvoice2|P2+A\endcsname{0.0}
\expandafter\def\csname cvlo@ext1.ext1|paired_diff_calibrated|audioseal_streaming_a0.5|presence|cosyvoice2|P2+A\endcsname{0.0}
\expandafter\def\csname cvhi@ext1.ext1|paired_diff_calibrated|audioseal_streaming_a0.5|presence|cosyvoice2|P2+A\endcsname{0.0}
\expandafter\def\csname cvd@ext1.ext1|paired_diff_calibrated|audioseal_streaming_a0.5|presence|cosyvoice2|P2+A\endcsname{300}
\expandafter\def\csname cv@ext1.ext1|paired_diff_calibrated|audioseal_streaming_a0.5|presence|cosyvoice2|P3\endcsname{0.0}
\expandafter\def\csname cvlo@ext1.ext1|paired_diff_calibrated|audioseal_streaming_a0.5|presence|cosyvoice2|P3\endcsname{0.0}
\expandafter\def\csname cvhi@ext1.ext1|paired_diff_calibrated|audioseal_streaming_a0.5|presence|cosyvoice2|P3\endcsname{0.0}
\expandafter\def\csname cvd@ext1.ext1|paired_diff_calibrated|audioseal_streaming_a0.5|presence|cosyvoice2|P3\endcsname{300}
\expandafter\def\csname cv@ext1.ext1|paired_diff_calibrated|audioseal_streaming_a0.5|presence|cosyvoice2|P3+A\endcsname{0.0}
\expandafter\def\csname cvlo@ext1.ext1|paired_diff_calibrated|audioseal_streaming_a0.5|presence|cosyvoice2|P3+A\endcsname{0.0}
\expandafter\def\csname cvhi@ext1.ext1|paired_diff_calibrated|audioseal_streaming_a0.5|presence|cosyvoice2|P3+A\endcsname{0.0}
\expandafter\def\csname cvd@ext1.ext1|paired_diff_calibrated|audioseal_streaming_a0.5|presence|cosyvoice2|P3+A\endcsname{300}
\expandafter\def\csname cv@ext1.ext1|paired_diff_calibrated|audioseal_streaming_a0.5|presence|cosyvoice2|P4a\endcsname{0.0}
\expandafter\def\csname cvlo@ext1.ext1|paired_diff_calibrated|audioseal_streaming_a0.5|presence|cosyvoice2|P4a\endcsname{0.0}
\expandafter\def\csname cvhi@ext1.ext1|paired_diff_calibrated|audioseal_streaming_a0.5|presence|cosyvoice2|P4a\endcsname{0.0}
\expandafter\def\csname cvd@ext1.ext1|paired_diff_calibrated|audioseal_streaming_a0.5|presence|cosyvoice2|P4a\endcsname{300}
\expandafter\def\csname cv@ext1.ext1|paired_diff_calibrated|audioseal_streaming_a0.5|presence|cosyvoice2|P4a+A\endcsname{-0.3}
\expandafter\def\csname cvlo@ext1.ext1|paired_diff_calibrated|audioseal_streaming_a0.5|presence|cosyvoice2|P4a+A\endcsname{-1.0}
\expandafter\def\csname cvhi@ext1.ext1|paired_diff_calibrated|audioseal_streaming_a0.5|presence|cosyvoice2|P4a+A\endcsname{0.0}
\expandafter\def\csname cvd@ext1.ext1|paired_diff_calibrated|audioseal_streaming_a0.5|presence|cosyvoice2|P4a+A\endcsname{300}
\expandafter\def\csname cv@ext1.ext1|paired_diff_calibrated|audioseal_streaming_a0.5|presence|f5tts|C0\endcsname{0.0}
\expandafter\def\csname cvlo@ext1.ext1|paired_diff_calibrated|audioseal_streaming_a0.5|presence|f5tts|C0\endcsname{0.0}
\expandafter\def\csname cvhi@ext1.ext1|paired_diff_calibrated|audioseal_streaming_a0.5|presence|f5tts|C0\endcsname{0.0}
\expandafter\def\csname cvd@ext1.ext1|paired_diff_calibrated|audioseal_streaming_a0.5|presence|f5tts|C0\endcsname{298}
\expandafter\def\csname cv@ext1.ext1|paired_diff_calibrated|audioseal_streaming_a0.5|presence|f5tts|P1\endcsname{0.0}
\expandafter\def\csname cvlo@ext1.ext1|paired_diff_calibrated|audioseal_streaming_a0.5|presence|f5tts|P1\endcsname{0.0}
\expandafter\def\csname cvhi@ext1.ext1|paired_diff_calibrated|audioseal_streaming_a0.5|presence|f5tts|P1\endcsname{0.0}
\expandafter\def\csname cvd@ext1.ext1|paired_diff_calibrated|audioseal_streaming_a0.5|presence|f5tts|P1\endcsname{298}
\expandafter\def\csname cv@ext1.ext1|paired_diff_calibrated|audioseal_streaming_a0.5|presence|f5tts|P1+A\endcsname{-0.3}
\expandafter\def\csname cvlo@ext1.ext1|paired_diff_calibrated|audioseal_streaming_a0.5|presence|f5tts|P1+A\endcsname{-1.0}
\expandafter\def\csname cvhi@ext1.ext1|paired_diff_calibrated|audioseal_streaming_a0.5|presence|f5tts|P1+A\endcsname{0.0}
\expandafter\def\csname cvd@ext1.ext1|paired_diff_calibrated|audioseal_streaming_a0.5|presence|f5tts|P1+A\endcsname{298}
\expandafter\def\csname cv@ext1.ext1|paired_diff_calibrated|audioseal_streaming_a0.5|presence|f5tts|P2\endcsname{49.7}
\expandafter\def\csname cvlo@ext1.ext1|paired_diff_calibrated|audioseal_streaming_a0.5|presence|f5tts|P2\endcsname{41.4}
\expandafter\def\csname cvhi@ext1.ext1|paired_diff_calibrated|audioseal_streaming_a0.5|presence|f5tts|P2\endcsname{57.1}
\expandafter\def\csname cvd@ext1.ext1|paired_diff_calibrated|audioseal_streaming_a0.5|presence|f5tts|P2\endcsname{298}
\expandafter\def\csname cv@ext1.ext1|paired_diff_calibrated|audioseal_streaming_a0.5|presence|f5tts|P2+A\endcsname{0.0}
\expandafter\def\csname cvlo@ext1.ext1|paired_diff_calibrated|audioseal_streaming_a0.5|presence|f5tts|P2+A\endcsname{0.0}
\expandafter\def\csname cvhi@ext1.ext1|paired_diff_calibrated|audioseal_streaming_a0.5|presence|f5tts|P2+A\endcsname{0.0}
\expandafter\def\csname cvd@ext1.ext1|paired_diff_calibrated|audioseal_streaming_a0.5|presence|f5tts|P2+A\endcsname{298}
\expandafter\def\csname cv@ext1.ext1|paired_diff_calibrated|audioseal_streaming_a0.5|presence|f5tts|P3\endcsname{0.0}
\expandafter\def\csname cvlo@ext1.ext1|paired_diff_calibrated|audioseal_streaming_a0.5|presence|f5tts|P3\endcsname{0.0}
\expandafter\def\csname cvhi@ext1.ext1|paired_diff_calibrated|audioseal_streaming_a0.5|presence|f5tts|P3\endcsname{0.0}
\expandafter\def\csname cvd@ext1.ext1|paired_diff_calibrated|audioseal_streaming_a0.5|presence|f5tts|P3\endcsname{298}
\expandafter\def\csname cv@ext1.ext1|paired_diff_calibrated|audioseal_streaming_a0.5|presence|f5tts|P3+A\endcsname{0.0}
\expandafter\def\csname cvlo@ext1.ext1|paired_diff_calibrated|audioseal_streaming_a0.5|presence|f5tts|P3+A\endcsname{0.0}
\expandafter\def\csname cvhi@ext1.ext1|paired_diff_calibrated|audioseal_streaming_a0.5|presence|f5tts|P3+A\endcsname{0.0}
\expandafter\def\csname cvd@ext1.ext1|paired_diff_calibrated|audioseal_streaming_a0.5|presence|f5tts|P3+A\endcsname{298}
\expandafter\def\csname cv@ext1.ext1|paired_diff_calibrated|audioseal_streaming_a0.5|presence|f5tts|P4a\endcsname{0.0}
\expandafter\def\csname cvlo@ext1.ext1|paired_diff_calibrated|audioseal_streaming_a0.5|presence|f5tts|P4a\endcsname{0.0}
\expandafter\def\csname cvhi@ext1.ext1|paired_diff_calibrated|audioseal_streaming_a0.5|presence|f5tts|P4a\endcsname{0.0}
\expandafter\def\csname cvd@ext1.ext1|paired_diff_calibrated|audioseal_streaming_a0.5|presence|f5tts|P4a\endcsname{298}
\expandafter\def\csname cv@ext1.ext1|paired_diff_calibrated|audioseal_streaming_a0.5|presence|f5tts|P4a+A\endcsname{-0.3}
\expandafter\def\csname cvlo@ext1.ext1|paired_diff_calibrated|audioseal_streaming_a0.5|presence|f5tts|P4a+A\endcsname{-1.0}
\expandafter\def\csname cvhi@ext1.ext1|paired_diff_calibrated|audioseal_streaming_a0.5|presence|f5tts|P4a+A\endcsname{0.0}
\expandafter\def\csname cvd@ext1.ext1|paired_diff_calibrated|audioseal_streaming_a0.5|presence|f5tts|P4a+A\endcsname{298}
\expandafter\def\csname cv@ext1.ext1|paired_diff_calibrated|aware_tol9|payload20|chatterbox|C0\endcsname{0.0}
\expandafter\def\csname cvlo@ext1.ext1|paired_diff_calibrated|aware_tol9|payload20|chatterbox|C0\endcsname{0.0}
\expandafter\def\csname cvhi@ext1.ext1|paired_diff_calibrated|aware_tol9|payload20|chatterbox|C0\endcsname{0.0}
\expandafter\def\csname cvd@ext1.ext1|paired_diff_calibrated|aware_tol9|payload20|chatterbox|C0\endcsname{300}
\expandafter\def\csname cv@ext1.ext1|paired_diff_calibrated|aware_tol9|payload20|chatterbox|P1\endcsname{3.3}
\expandafter\def\csname cvlo@ext1.ext1|paired_diff_calibrated|aware_tol9|payload20|chatterbox|P1\endcsname{-4.3}
\expandafter\def\csname cvhi@ext1.ext1|paired_diff_calibrated|aware_tol9|payload20|chatterbox|P1\endcsname{10.4}
\expandafter\def\csname cvd@ext1.ext1|paired_diff_calibrated|aware_tol9|payload20|chatterbox|P1\endcsname{300}
\expandafter\def\csname cv@ext1.ext1|paired_diff_calibrated|aware_tol9|payload20|chatterbox|P1+A\endcsname{-1.0}
\expandafter\def\csname cvlo@ext1.ext1|paired_diff_calibrated|aware_tol9|payload20|chatterbox|P1+A\endcsname{-7.7}
\expandafter\def\csname cvhi@ext1.ext1|paired_diff_calibrated|aware_tol9|payload20|chatterbox|P1+A\endcsname{5.7}
\expandafter\def\csname cvd@ext1.ext1|paired_diff_calibrated|aware_tol9|payload20|chatterbox|P1+A\endcsname{300}
\expandafter\def\csname cv@ext1.ext1|paired_diff_calibrated|aware_tol9|payload20|chatterbox|P2\endcsname{7.3}
\expandafter\def\csname cvlo@ext1.ext1|paired_diff_calibrated|aware_tol9|payload20|chatterbox|P2\endcsname{0.3}
\expandafter\def\csname cvhi@ext1.ext1|paired_diff_calibrated|aware_tol9|payload20|chatterbox|P2\endcsname{14.3}
\expandafter\def\csname cvd@ext1.ext1|paired_diff_calibrated|aware_tol9|payload20|chatterbox|P2\endcsname{300}
\expandafter\def\csname cv@ext1.ext1|paired_diff_calibrated|aware_tol9|payload20|chatterbox|P2+A\endcsname{1.3}
\expandafter\def\csname cvlo@ext1.ext1|paired_diff_calibrated|aware_tol9|payload20|chatterbox|P2+A\endcsname{-6.7}
\expandafter\def\csname cvhi@ext1.ext1|paired_diff_calibrated|aware_tol9|payload20|chatterbox|P2+A\endcsname{9.5}
\expandafter\def\csname cvd@ext1.ext1|paired_diff_calibrated|aware_tol9|payload20|chatterbox|P2+A\endcsname{300}
\expandafter\def\csname cv@ext1.ext1|paired_diff_calibrated|aware_tol9|payload20|chatterbox|P3\endcsname{-5.0}
\expandafter\def\csname cvlo@ext1.ext1|paired_diff_calibrated|aware_tol9|payload20|chatterbox|P3\endcsname{-11.3}
\expandafter\def\csname cvhi@ext1.ext1|paired_diff_calibrated|aware_tol9|payload20|chatterbox|P3\endcsname{1.7}
\expandafter\def\csname cvd@ext1.ext1|paired_diff_calibrated|aware_tol9|payload20|chatterbox|P3\endcsname{300}
\expandafter\def\csname cv@ext1.ext1|paired_diff_calibrated|aware_tol9|payload20|chatterbox|P3+A\endcsname{-5.3}
\expandafter\def\csname cvlo@ext1.ext1|paired_diff_calibrated|aware_tol9|payload20|chatterbox|P3+A\endcsname{-12.5}
\expandafter\def\csname cvhi@ext1.ext1|paired_diff_calibrated|aware_tol9|payload20|chatterbox|P3+A\endcsname{2.0}
\expandafter\def\csname cvd@ext1.ext1|paired_diff_calibrated|aware_tol9|payload20|chatterbox|P3+A\endcsname{300}
\expandafter\def\csname cv@ext1.ext1|paired_diff_calibrated|aware_tol9|payload20|chatterbox|P4a\endcsname{-9.3}
\expandafter\def\csname cvlo@ext1.ext1|paired_diff_calibrated|aware_tol9|payload20|chatterbox|P4a\endcsname{-16.0}
\expandafter\def\csname cvhi@ext1.ext1|paired_diff_calibrated|aware_tol9|payload20|chatterbox|P4a\endcsname{-2.0}
\expandafter\def\csname cvd@ext1.ext1|paired_diff_calibrated|aware_tol9|payload20|chatterbox|P4a\endcsname{300}
\expandafter\def\csname cv@ext1.ext1|paired_diff_calibrated|aware_tol9|payload20|chatterbox|P4a+A\endcsname{-7.7}
\expandafter\def\csname cvlo@ext1.ext1|paired_diff_calibrated|aware_tol9|payload20|chatterbox|P4a+A\endcsname{-12.9}
\expandafter\def\csname cvhi@ext1.ext1|paired_diff_calibrated|aware_tol9|payload20|chatterbox|P4a+A\endcsname{-2.3}
\expandafter\def\csname cvd@ext1.ext1|paired_diff_calibrated|aware_tol9|payload20|chatterbox|P4a+A\endcsname{300}
\expandafter\def\csname cv@ext1.ext1|paired_diff_calibrated|aware_tol9|payload20|cosyvoice2|C0\endcsname{0.0}
\expandafter\def\csname cvlo@ext1.ext1|paired_diff_calibrated|aware_tol9|payload20|cosyvoice2|C0\endcsname{0.0}
\expandafter\def\csname cvhi@ext1.ext1|paired_diff_calibrated|aware_tol9|payload20|cosyvoice2|C0\endcsname{0.0}
\expandafter\def\csname cvd@ext1.ext1|paired_diff_calibrated|aware_tol9|payload20|cosyvoice2|C0\endcsname{300}
\expandafter\def\csname cv@ext1.ext1|paired_diff_calibrated|aware_tol9|payload20|cosyvoice2|P1\endcsname{-2.3}
\expandafter\def\csname cvlo@ext1.ext1|paired_diff_calibrated|aware_tol9|payload20|cosyvoice2|P1\endcsname{-9.4}
\expandafter\def\csname cvhi@ext1.ext1|paired_diff_calibrated|aware_tol9|payload20|cosyvoice2|P1\endcsname{4.4}
\expandafter\def\csname cvd@ext1.ext1|paired_diff_calibrated|aware_tol9|payload20|cosyvoice2|P1\endcsname{300}
\expandafter\def\csname cv@ext1.ext1|paired_diff_calibrated|aware_tol9|payload20|cosyvoice2|P1+A\endcsname{2.3}
\expandafter\def\csname cvlo@ext1.ext1|paired_diff_calibrated|aware_tol9|payload20|cosyvoice2|P1+A\endcsname{-4.0}
\expandafter\def\csname cvhi@ext1.ext1|paired_diff_calibrated|aware_tol9|payload20|cosyvoice2|P1+A\endcsname{8.6}
\expandafter\def\csname cvd@ext1.ext1|paired_diff_calibrated|aware_tol9|payload20|cosyvoice2|P1+A\endcsname{300}
\expandafter\def\csname cv@ext1.ext1|paired_diff_calibrated|aware_tol9|payload20|cosyvoice2|P2\endcsname{5.3}
\expandafter\def\csname cvlo@ext1.ext1|paired_diff_calibrated|aware_tol9|payload20|cosyvoice2|P2\endcsname{-2.7}
\expandafter\def\csname cvhi@ext1.ext1|paired_diff_calibrated|aware_tol9|payload20|cosyvoice2|P2\endcsname{13.0}
\expandafter\def\csname cvd@ext1.ext1|paired_diff_calibrated|aware_tol9|payload20|cosyvoice2|P2\endcsname{300}
\expandafter\def\csname cv@ext1.ext1|paired_diff_calibrated|aware_tol9|payload20|cosyvoice2|P2+A\endcsname{3.3}
\expandafter\def\csname cvlo@ext1.ext1|paired_diff_calibrated|aware_tol9|payload20|cosyvoice2|P2+A\endcsname{-4.0}
\expandafter\def\csname cvhi@ext1.ext1|paired_diff_calibrated|aware_tol9|payload20|cosyvoice2|P2+A\endcsname{10.6}
\expandafter\def\csname cvd@ext1.ext1|paired_diff_calibrated|aware_tol9|payload20|cosyvoice2|P2+A\endcsname{300}
\expandafter\def\csname cv@ext1.ext1|paired_diff_calibrated|aware_tol9|payload20|cosyvoice2|P3\endcsname{-9.0}
\expandafter\def\csname cvlo@ext1.ext1|paired_diff_calibrated|aware_tol9|payload20|cosyvoice2|P3\endcsname{-15.7}
\expandafter\def\csname cvhi@ext1.ext1|paired_diff_calibrated|aware_tol9|payload20|cosyvoice2|P3\endcsname{-2.0}
\expandafter\def\csname cvd@ext1.ext1|paired_diff_calibrated|aware_tol9|payload20|cosyvoice2|P3\endcsname{300}
\expandafter\def\csname cv@ext1.ext1|paired_diff_calibrated|aware_tol9|payload20|cosyvoice2|P3+A\endcsname{-8.7}
\expandafter\def\csname cvlo@ext1.ext1|paired_diff_calibrated|aware_tol9|payload20|cosyvoice2|P3+A\endcsname{-16.2}
\expandafter\def\csname cvhi@ext1.ext1|paired_diff_calibrated|aware_tol9|payload20|cosyvoice2|P3+A\endcsname{-1.0}
\expandafter\def\csname cvd@ext1.ext1|paired_diff_calibrated|aware_tol9|payload20|cosyvoice2|P3+A\endcsname{300}
\expandafter\def\csname cv@ext1.ext1|paired_diff_calibrated|aware_tol9|payload20|cosyvoice2|P4a\endcsname{-8.0}
\expandafter\def\csname cvlo@ext1.ext1|paired_diff_calibrated|aware_tol9|payload20|cosyvoice2|P4a\endcsname{-14.7}
\expandafter\def\csname cvhi@ext1.ext1|paired_diff_calibrated|aware_tol9|payload20|cosyvoice2|P4a\endcsname{-1.0}
\expandafter\def\csname cvd@ext1.ext1|paired_diff_calibrated|aware_tol9|payload20|cosyvoice2|P4a\endcsname{300}
\expandafter\def\csname cv@ext1.ext1|paired_diff_calibrated|aware_tol9|payload20|cosyvoice2|P4a+A\endcsname{-5.3}
\expandafter\def\csname cvlo@ext1.ext1|paired_diff_calibrated|aware_tol9|payload20|cosyvoice2|P4a+A\endcsname{-11.1}
\expandafter\def\csname cvhi@ext1.ext1|paired_diff_calibrated|aware_tol9|payload20|cosyvoice2|P4a+A\endcsname{0.3}
\expandafter\def\csname cvd@ext1.ext1|paired_diff_calibrated|aware_tol9|payload20|cosyvoice2|P4a+A\endcsname{300}
\expandafter\def\csname cv@ext1.ext1|paired_diff_calibrated|aware_tol9|payload20|f5tts|C0\endcsname{-0.3}
\expandafter\def\csname cvlo@ext1.ext1|paired_diff_calibrated|aware_tol9|payload20|f5tts|C0\endcsname{-1.0}
\expandafter\def\csname cvhi@ext1.ext1|paired_diff_calibrated|aware_tol9|payload20|f5tts|C0\endcsname{0.0}
\expandafter\def\csname cvd@ext1.ext1|paired_diff_calibrated|aware_tol9|payload20|f5tts|C0\endcsname{298}
\expandafter\def\csname cv@ext1.ext1|paired_diff_calibrated|aware_tol9|payload20|f5tts|P1\endcsname{0.3}
\expandafter\def\csname cvlo@ext1.ext1|paired_diff_calibrated|aware_tol9|payload20|f5tts|P1\endcsname{-6.8}
\expandafter\def\csname cvhi@ext1.ext1|paired_diff_calibrated|aware_tol9|payload20|f5tts|P1\endcsname{7.1}
\expandafter\def\csname cvd@ext1.ext1|paired_diff_calibrated|aware_tol9|payload20|f5tts|P1\endcsname{298}
\expandafter\def\csname cv@ext1.ext1|paired_diff_calibrated|aware_tol9|payload20|f5tts|P1+A\endcsname{-1.7}
\expandafter\def\csname cvlo@ext1.ext1|paired_diff_calibrated|aware_tol9|payload20|f5tts|P1+A\endcsname{-8.9}
\expandafter\def\csname cvhi@ext1.ext1|paired_diff_calibrated|aware_tol9|payload20|f5tts|P1+A\endcsname{5.1}
\expandafter\def\csname cvd@ext1.ext1|paired_diff_calibrated|aware_tol9|payload20|f5tts|P1+A\endcsname{298}
\expandafter\def\csname cv@ext1.ext1|paired_diff_calibrated|aware_tol9|payload20|f5tts|P2\endcsname{7.7}
\expandafter\def\csname cvlo@ext1.ext1|paired_diff_calibrated|aware_tol9|payload20|f5tts|P2\endcsname{1.0}
\expandafter\def\csname cvhi@ext1.ext1|paired_diff_calibrated|aware_tol9|payload20|f5tts|P2\endcsname{14.0}
\expandafter\def\csname cvd@ext1.ext1|paired_diff_calibrated|aware_tol9|payload20|f5tts|P2\endcsname{298}
\expandafter\def\csname cv@ext1.ext1|paired_diff_calibrated|aware_tol9|payload20|f5tts|P2+A\endcsname{-0.7}
\expandafter\def\csname cvlo@ext1.ext1|paired_diff_calibrated|aware_tol9|payload20|f5tts|P2+A\endcsname{-8.0}
\expandafter\def\csname cvhi@ext1.ext1|paired_diff_calibrated|aware_tol9|payload20|f5tts|P2+A\endcsname{6.1}
\expandafter\def\csname cvd@ext1.ext1|paired_diff_calibrated|aware_tol9|payload20|f5tts|P2+A\endcsname{298}
\expandafter\def\csname cv@ext1.ext1|paired_diff_calibrated|aware_tol9|payload20|f5tts|P3\endcsname{-5.7}
\expandafter\def\csname cvlo@ext1.ext1|paired_diff_calibrated|aware_tol9|payload20|f5tts|P3\endcsname{-11.9}
\expandafter\def\csname cvhi@ext1.ext1|paired_diff_calibrated|aware_tol9|payload20|f5tts|P3\endcsname{0.7}
\expandafter\def\csname cvd@ext1.ext1|paired_diff_calibrated|aware_tol9|payload20|f5tts|P3\endcsname{298}
\expandafter\def\csname cv@ext1.ext1|paired_diff_calibrated|aware_tol9|payload20|f5tts|P3+A\endcsname{-9.4}
\expandafter\def\csname cvlo@ext1.ext1|paired_diff_calibrated|aware_tol9|payload20|f5tts|P3+A\endcsname{-16.1}
\expandafter\def\csname cvhi@ext1.ext1|paired_diff_calibrated|aware_tol9|payload20|f5tts|P3+A\endcsname{-2.7}
\expandafter\def\csname cvd@ext1.ext1|paired_diff_calibrated|aware_tol9|payload20|f5tts|P3+A\endcsname{298}
\expandafter\def\csname cv@ext1.ext1|paired_diff_calibrated|aware_tol9|payload20|f5tts|P4a\endcsname{-2.7}
\expandafter\def\csname cvlo@ext1.ext1|paired_diff_calibrated|aware_tol9|payload20|f5tts|P4a\endcsname{-9.4}
\expandafter\def\csname cvhi@ext1.ext1|paired_diff_calibrated|aware_tol9|payload20|f5tts|P4a\endcsname{4.4}
\expandafter\def\csname cvd@ext1.ext1|paired_diff_calibrated|aware_tol9|payload20|f5tts|P4a\endcsname{298}
\expandafter\def\csname cv@ext1.ext1|paired_diff_calibrated|aware_tol9|payload20|f5tts|P4a+A\endcsname{-3.4}
\expandafter\def\csname cvlo@ext1.ext1|paired_diff_calibrated|aware_tol9|payload20|f5tts|P4a+A\endcsname{-8.3}
\expandafter\def\csname cvhi@ext1.ext1|paired_diff_calibrated|aware_tol9|payload20|f5tts|P4a+A\endcsname{1.7}
\expandafter\def\csname cvd@ext1.ext1|paired_diff_calibrated|aware_tol9|payload20|f5tts|P4a+A\endcsname{298}
\expandafter\def\csname cv@ext1.ext1|paired_diff_calibrated|aware_tol9|presence|chatterbox|C0\endcsname{0.0}
\expandafter\def\csname cvlo@ext1.ext1|paired_diff_calibrated|aware_tol9|presence|chatterbox|C0\endcsname{0.0}
\expandafter\def\csname cvhi@ext1.ext1|paired_diff_calibrated|aware_tol9|presence|chatterbox|C0\endcsname{0.0}
\expandafter\def\csname cvd@ext1.ext1|paired_diff_calibrated|aware_tol9|presence|chatterbox|C0\endcsname{300}
\expandafter\def\csname cv@ext1.ext1|paired_diff_calibrated|aware_tol9|presence|chatterbox|P1\endcsname{5.7}
\expandafter\def\csname cvlo@ext1.ext1|paired_diff_calibrated|aware_tol9|presence|chatterbox|P1\endcsname{-0.7}
\expandafter\def\csname cvhi@ext1.ext1|paired_diff_calibrated|aware_tol9|presence|chatterbox|P1\endcsname{11.8}
\expandafter\def\csname cvd@ext1.ext1|paired_diff_calibrated|aware_tol9|presence|chatterbox|P1\endcsname{300}
\expandafter\def\csname cv@ext1.ext1|paired_diff_calibrated|aware_tol9|presence|chatterbox|P1+A\endcsname{4.0}
\expandafter\def\csname cvlo@ext1.ext1|paired_diff_calibrated|aware_tol9|presence|chatterbox|P1+A\endcsname{-3.0}
\expandafter\def\csname cvhi@ext1.ext1|paired_diff_calibrated|aware_tol9|presence|chatterbox|P1+A\endcsname{10.7}
\expandafter\def\csname cvd@ext1.ext1|paired_diff_calibrated|aware_tol9|presence|chatterbox|P1+A\endcsname{300}
\expandafter\def\csname cv@ext1.ext1|paired_diff_calibrated|aware_tol9|presence|chatterbox|P2\endcsname{9.7}
\expandafter\def\csname cvlo@ext1.ext1|paired_diff_calibrated|aware_tol9|presence|chatterbox|P2\endcsname{2.0}
\expandafter\def\csname cvhi@ext1.ext1|paired_diff_calibrated|aware_tol9|presence|chatterbox|P2\endcsname{17.3}
\expandafter\def\csname cvd@ext1.ext1|paired_diff_calibrated|aware_tol9|presence|chatterbox|P2\endcsname{300}
\expandafter\def\csname cv@ext1.ext1|paired_diff_calibrated|aware_tol9|presence|chatterbox|P2+A\endcsname{4.0}
\expandafter\def\csname cvlo@ext1.ext1|paired_diff_calibrated|aware_tol9|presence|chatterbox|P2+A\endcsname{-2.3}
\expandafter\def\csname cvhi@ext1.ext1|paired_diff_calibrated|aware_tol9|presence|chatterbox|P2+A\endcsname{10.3}
\expandafter\def\csname cvd@ext1.ext1|paired_diff_calibrated|aware_tol9|presence|chatterbox|P2+A\endcsname{300}
\expandafter\def\csname cv@ext1.ext1|paired_diff_calibrated|aware_tol9|presence|chatterbox|P3\endcsname{-8.3}
\expandafter\def\csname cvlo@ext1.ext1|paired_diff_calibrated|aware_tol9|presence|chatterbox|P3\endcsname{-14.5}
\expandafter\def\csname cvhi@ext1.ext1|paired_diff_calibrated|aware_tol9|presence|chatterbox|P3\endcsname{-1.7}
\expandafter\def\csname cvd@ext1.ext1|paired_diff_calibrated|aware_tol9|presence|chatterbox|P3\endcsname{300}
\expandafter\def\csname cv@ext1.ext1|paired_diff_calibrated|aware_tol9|presence|chatterbox|P3+A\endcsname{-3.7}
\expandafter\def\csname cvlo@ext1.ext1|paired_diff_calibrated|aware_tol9|presence|chatterbox|P3+A\endcsname{-9.0}
\expandafter\def\csname cvhi@ext1.ext1|paired_diff_calibrated|aware_tol9|presence|chatterbox|P3+A\endcsname{2.0}
\expandafter\def\csname cvd@ext1.ext1|paired_diff_calibrated|aware_tol9|presence|chatterbox|P3+A\endcsname{300}
\expandafter\def\csname cv@ext1.ext1|paired_diff_calibrated|aware_tol9|presence|chatterbox|P4a\endcsname{0.7}
\expandafter\def\csname cvlo@ext1.ext1|paired_diff_calibrated|aware_tol9|presence|chatterbox|P4a\endcsname{-0.7}
\expandafter\def\csname cvhi@ext1.ext1|paired_diff_calibrated|aware_tol9|presence|chatterbox|P4a\endcsname{2.0}
\expandafter\def\csname cvd@ext1.ext1|paired_diff_calibrated|aware_tol9|presence|chatterbox|P4a\endcsname{300}
\expandafter\def\csname cv@ext1.ext1|paired_diff_calibrated|aware_tol9|presence|chatterbox|P4a+A\endcsname{1.3}
\expandafter\def\csname cvlo@ext1.ext1|paired_diff_calibrated|aware_tol9|presence|chatterbox|P4a+A\endcsname{0.0}
\expandafter\def\csname cvhi@ext1.ext1|paired_diff_calibrated|aware_tol9|presence|chatterbox|P4a+A\endcsname{3.0}
\expandafter\def\csname cvd@ext1.ext1|paired_diff_calibrated|aware_tol9|presence|chatterbox|P4a+A\endcsname{300}
\expandafter\def\csname cv@ext1.ext1|paired_diff_calibrated|aware_tol9|presence|cosyvoice2|C0\endcsname{0.0}
\expandafter\def\csname cvlo@ext1.ext1|paired_diff_calibrated|aware_tol9|presence|cosyvoice2|C0\endcsname{0.0}
\expandafter\def\csname cvhi@ext1.ext1|paired_diff_calibrated|aware_tol9|presence|cosyvoice2|C0\endcsname{0.0}
\expandafter\def\csname cvd@ext1.ext1|paired_diff_calibrated|aware_tol9|presence|cosyvoice2|C0\endcsname{300}
\expandafter\def\csname cv@ext1.ext1|paired_diff_calibrated|aware_tol9|presence|cosyvoice2|P1\endcsname{7.0}
\expandafter\def\csname cvlo@ext1.ext1|paired_diff_calibrated|aware_tol9|presence|cosyvoice2|P1\endcsname{-1.0}
\expandafter\def\csname cvhi@ext1.ext1|paired_diff_calibrated|aware_tol9|presence|cosyvoice2|P1\endcsname{15.3}
\expandafter\def\csname cvd@ext1.ext1|paired_diff_calibrated|aware_tol9|presence|cosyvoice2|P1\endcsname{300}
\expandafter\def\csname cv@ext1.ext1|paired_diff_calibrated|aware_tol9|presence|cosyvoice2|P1+A\endcsname{9.0}
\expandafter\def\csname cvlo@ext1.ext1|paired_diff_calibrated|aware_tol9|presence|cosyvoice2|P1+A\endcsname{1.7}
\expandafter\def\csname cvhi@ext1.ext1|paired_diff_calibrated|aware_tol9|presence|cosyvoice2|P1+A\endcsname{16.2}
\expandafter\def\csname cvd@ext1.ext1|paired_diff_calibrated|aware_tol9|presence|cosyvoice2|P1+A\endcsname{300}
\expandafter\def\csname cv@ext1.ext1|paired_diff_calibrated|aware_tol9|presence|cosyvoice2|P2\endcsname{9.0}
\expandafter\def\csname cvlo@ext1.ext1|paired_diff_calibrated|aware_tol9|presence|cosyvoice2|P2\endcsname{0.3}
\expandafter\def\csname cvhi@ext1.ext1|paired_diff_calibrated|aware_tol9|presence|cosyvoice2|P2\endcsname{17.4}
\expandafter\def\csname cvd@ext1.ext1|paired_diff_calibrated|aware_tol9|presence|cosyvoice2|P2\endcsname{300}
\expandafter\def\csname cv@ext1.ext1|paired_diff_calibrated|aware_tol9|presence|cosyvoice2|P2+A\endcsname{7.0}
\expandafter\def\csname cvlo@ext1.ext1|paired_diff_calibrated|aware_tol9|presence|cosyvoice2|P2+A\endcsname{0.3}
\expandafter\def\csname cvhi@ext1.ext1|paired_diff_calibrated|aware_tol9|presence|cosyvoice2|P2+A\endcsname{14.0}
\expandafter\def\csname cvd@ext1.ext1|paired_diff_calibrated|aware_tol9|presence|cosyvoice2|P2+A\endcsname{300}
\expandafter\def\csname cv@ext1.ext1|paired_diff_calibrated|aware_tol9|presence|cosyvoice2|P3\endcsname{-7.3}
\expandafter\def\csname cvlo@ext1.ext1|paired_diff_calibrated|aware_tol9|presence|cosyvoice2|P3\endcsname{-14.1}
\expandafter\def\csname cvhi@ext1.ext1|paired_diff_calibrated|aware_tol9|presence|cosyvoice2|P3\endcsname{-0.7}
\expandafter\def\csname cvd@ext1.ext1|paired_diff_calibrated|aware_tol9|presence|cosyvoice2|P3\endcsname{300}
\expandafter\def\csname cv@ext1.ext1|paired_diff_calibrated|aware_tol9|presence|cosyvoice2|P3+A\endcsname{-3.7}
\expandafter\def\csname cvlo@ext1.ext1|paired_diff_calibrated|aware_tol9|presence|cosyvoice2|P3+A\endcsname{-10.2}
\expandafter\def\csname cvhi@ext1.ext1|paired_diff_calibrated|aware_tol9|presence|cosyvoice2|P3+A\endcsname{3.0}
\expandafter\def\csname cvd@ext1.ext1|paired_diff_calibrated|aware_tol9|presence|cosyvoice2|P3+A\endcsname{300}
\expandafter\def\csname cv@ext1.ext1|paired_diff_calibrated|aware_tol9|presence|cosyvoice2|P4a\endcsname{1.0}
\expandafter\def\csname cvlo@ext1.ext1|paired_diff_calibrated|aware_tol9|presence|cosyvoice2|P4a\endcsname{-0.3}
\expandafter\def\csname cvhi@ext1.ext1|paired_diff_calibrated|aware_tol9|presence|cosyvoice2|P4a\endcsname{2.4}
\expandafter\def\csname cvd@ext1.ext1|paired_diff_calibrated|aware_tol9|presence|cosyvoice2|P4a\endcsname{300}
\expandafter\def\csname cv@ext1.ext1|paired_diff_calibrated|aware_tol9|presence|cosyvoice2|P4a+A\endcsname{1.7}
\expandafter\def\csname cvlo@ext1.ext1|paired_diff_calibrated|aware_tol9|presence|cosyvoice2|P4a+A\endcsname{0.0}
\expandafter\def\csname cvhi@ext1.ext1|paired_diff_calibrated|aware_tol9|presence|cosyvoice2|P4a+A\endcsname{3.7}
\expandafter\def\csname cvd@ext1.ext1|paired_diff_calibrated|aware_tol9|presence|cosyvoice2|P4a+A\endcsname{300}
\expandafter\def\csname cv@ext1.ext1|paired_diff_calibrated|aware_tol9|presence|f5tts|C0\endcsname{0.0}
\expandafter\def\csname cvlo@ext1.ext1|paired_diff_calibrated|aware_tol9|presence|f5tts|C0\endcsname{0.0}
\expandafter\def\csname cvhi@ext1.ext1|paired_diff_calibrated|aware_tol9|presence|f5tts|C0\endcsname{0.0}
\expandafter\def\csname cvd@ext1.ext1|paired_diff_calibrated|aware_tol9|presence|f5tts|C0\endcsname{298}
\expandafter\def\csname cv@ext1.ext1|paired_diff_calibrated|aware_tol9|presence|f5tts|P1\endcsname{-6.0}
\expandafter\def\csname cvlo@ext1.ext1|paired_diff_calibrated|aware_tol9|presence|f5tts|P1\endcsname{-12.8}
\expandafter\def\csname cvhi@ext1.ext1|paired_diff_calibrated|aware_tol9|presence|f5tts|P1\endcsname{1.0}
\expandafter\def\csname cvd@ext1.ext1|paired_diff_calibrated|aware_tol9|presence|f5tts|P1\endcsname{298}
\expandafter\def\csname cv@ext1.ext1|paired_diff_calibrated|aware_tol9|presence|f5tts|P1+A\endcsname{-9.1}
\expandafter\def\csname cvlo@ext1.ext1|paired_diff_calibrated|aware_tol9|presence|f5tts|P1+A\endcsname{-15.9}
\expandafter\def\csname cvhi@ext1.ext1|paired_diff_calibrated|aware_tol9|presence|f5tts|P1+A\endcsname{-2.0}
\expandafter\def\csname cvd@ext1.ext1|paired_diff_calibrated|aware_tol9|presence|f5tts|P1+A\endcsname{298}
\expandafter\def\csname cv@ext1.ext1|paired_diff_calibrated|aware_tol9|presence|f5tts|P2\endcsname{-1.7}
\expandafter\def\csname cvlo@ext1.ext1|paired_diff_calibrated|aware_tol9|presence|f5tts|P2\endcsname{-9.4}
\expandafter\def\csname cvhi@ext1.ext1|paired_diff_calibrated|aware_tol9|presence|f5tts|P2\endcsname{6.0}
\expandafter\def\csname cvd@ext1.ext1|paired_diff_calibrated|aware_tol9|presence|f5tts|P2\endcsname{298}
\expandafter\def\csname cv@ext1.ext1|paired_diff_calibrated|aware_tol9|presence|f5tts|P2+A\endcsname{-3.7}
\expandafter\def\csname cvlo@ext1.ext1|paired_diff_calibrated|aware_tol9|presence|f5tts|P2+A\endcsname{-9.7}
\expandafter\def\csname cvhi@ext1.ext1|paired_diff_calibrated|aware_tol9|presence|f5tts|P2+A\endcsname{2.3}
\expandafter\def\csname cvd@ext1.ext1|paired_diff_calibrated|aware_tol9|presence|f5tts|P2+A\endcsname{298}
\expandafter\def\csname cv@ext1.ext1|paired_diff_calibrated|aware_tol9|presence|f5tts|P3\endcsname{-10.7}
\expandafter\def\csname cvlo@ext1.ext1|paired_diff_calibrated|aware_tol9|presence|f5tts|P3\endcsname{-17.6}
\expandafter\def\csname cvhi@ext1.ext1|paired_diff_calibrated|aware_tol9|presence|f5tts|P3\endcsname{-3.4}
\expandafter\def\csname cvd@ext1.ext1|paired_diff_calibrated|aware_tol9|presence|f5tts|P3\endcsname{298}
\expandafter\def\csname cv@ext1.ext1|paired_diff_calibrated|aware_tol9|presence|f5tts|P3+A\endcsname{-7.7}
\expandafter\def\csname cvlo@ext1.ext1|paired_diff_calibrated|aware_tol9|presence|f5tts|P3+A\endcsname{-13.9}
\expandafter\def\csname cvhi@ext1.ext1|paired_diff_calibrated|aware_tol9|presence|f5tts|P3+A\endcsname{-1.3}
\expandafter\def\csname cvd@ext1.ext1|paired_diff_calibrated|aware_tol9|presence|f5tts|P3+A\endcsname{298}
\expandafter\def\csname cv@ext1.ext1|paired_diff_calibrated|aware_tol9|presence|f5tts|P4a\endcsname{0.0}
\expandafter\def\csname cvlo@ext1.ext1|paired_diff_calibrated|aware_tol9|presence|f5tts|P4a\endcsname{-1.0}
\expandafter\def\csname cvhi@ext1.ext1|paired_diff_calibrated|aware_tol9|presence|f5tts|P4a\endcsname{1.0}
\expandafter\def\csname cvd@ext1.ext1|paired_diff_calibrated|aware_tol9|presence|f5tts|P4a\endcsname{298}
\expandafter\def\csname cv@ext1.ext1|paired_diff_calibrated|aware_tol9|presence|f5tts|P4a+A\endcsname{1.0}
\expandafter\def\csname cvlo@ext1.ext1|paired_diff_calibrated|aware_tol9|presence|f5tts|P4a+A\endcsname{-0.3}
\expandafter\def\csname cvhi@ext1.ext1|paired_diff_calibrated|aware_tol9|presence|f5tts|P4a+A\endcsname{2.4}
\expandafter\def\csname cvd@ext1.ext1|paired_diff_calibrated|aware_tol9|presence|f5tts|P4a+A\endcsname{298}
\expandafter\def\csname cv@ext1.ext1|paired_diff_calibrated|aware|payload20|chatterbox|C0\endcsname{0.0}
\expandafter\def\csname cvlo@ext1.ext1|paired_diff_calibrated|aware|payload20|chatterbox|C0\endcsname{0.0}
\expandafter\def\csname cvhi@ext1.ext1|paired_diff_calibrated|aware|payload20|chatterbox|C0\endcsname{0.0}
\expandafter\def\csname cvd@ext1.ext1|paired_diff_calibrated|aware|payload20|chatterbox|C0\endcsname{300}
\expandafter\def\csname cv@ext1.ext1|paired_diff_calibrated|aware|payload20|chatterbox|P1\endcsname{-1.0}
\expandafter\def\csname cvlo@ext1.ext1|paired_diff_calibrated|aware|payload20|chatterbox|P1\endcsname{-6.8}
\expandafter\def\csname cvhi@ext1.ext1|paired_diff_calibrated|aware|payload20|chatterbox|P1\endcsname{5.0}
\expandafter\def\csname cvd@ext1.ext1|paired_diff_calibrated|aware|payload20|chatterbox|P1\endcsname{300}
\expandafter\def\csname cv@ext1.ext1|paired_diff_calibrated|aware|payload20|chatterbox|P1+A\endcsname{-0.7}
\expandafter\def\csname cvlo@ext1.ext1|paired_diff_calibrated|aware|payload20|chatterbox|P1+A\endcsname{-6.6}
\expandafter\def\csname cvhi@ext1.ext1|paired_diff_calibrated|aware|payload20|chatterbox|P1+A\endcsname{5.0}
\expandafter\def\csname cvd@ext1.ext1|paired_diff_calibrated|aware|payload20|chatterbox|P1+A\endcsname{300}
\expandafter\def\csname cv@ext1.ext1|paired_diff_calibrated|aware|payload20|chatterbox|P2\endcsname{7.3}
\expandafter\def\csname cvlo@ext1.ext1|paired_diff_calibrated|aware|payload20|chatterbox|P2\endcsname{0.7}
\expandafter\def\csname cvhi@ext1.ext1|paired_diff_calibrated|aware|payload20|chatterbox|P2\endcsname{14.3}
\expandafter\def\csname cvd@ext1.ext1|paired_diff_calibrated|aware|payload20|chatterbox|P2\endcsname{300}
\expandafter\def\csname cv@ext1.ext1|paired_diff_calibrated|aware|payload20|chatterbox|P2+A\endcsname{-0.3}
\expandafter\def\csname cvlo@ext1.ext1|paired_diff_calibrated|aware|payload20|chatterbox|P2+A\endcsname{-7.7}
\expandafter\def\csname cvhi@ext1.ext1|paired_diff_calibrated|aware|payload20|chatterbox|P2+A\endcsname{6.7}
\expandafter\def\csname cvd@ext1.ext1|paired_diff_calibrated|aware|payload20|chatterbox|P2+A\endcsname{300}
\expandafter\def\csname cv@ext1.ext1|paired_diff_calibrated|aware|payload20|chatterbox|P3\endcsname{-0.7}
\expandafter\def\csname cvlo@ext1.ext1|paired_diff_calibrated|aware|payload20|chatterbox|P3\endcsname{-4.7}
\expandafter\def\csname cvhi@ext1.ext1|paired_diff_calibrated|aware|payload20|chatterbox|P3\endcsname{3.6}
\expandafter\def\csname cvd@ext1.ext1|paired_diff_calibrated|aware|payload20|chatterbox|P3\endcsname{300}
\expandafter\def\csname cv@ext1.ext1|paired_diff_calibrated|aware|payload20|chatterbox|P3+A\endcsname{-1.7}
\expandafter\def\csname cvlo@ext1.ext1|paired_diff_calibrated|aware|payload20|chatterbox|P3+A\endcsname{-9.2}
\expandafter\def\csname cvhi@ext1.ext1|paired_diff_calibrated|aware|payload20|chatterbox|P3+A\endcsname{5.9}
\expandafter\def\csname cvd@ext1.ext1|paired_diff_calibrated|aware|payload20|chatterbox|P3+A\endcsname{300}
\expandafter\def\csname cv@ext1.ext1|paired_diff_calibrated|aware|payload20|chatterbox|P4a\endcsname{1.3}
\expandafter\def\csname cvlo@ext1.ext1|paired_diff_calibrated|aware|payload20|chatterbox|P4a\endcsname{-5.7}
\expandafter\def\csname cvhi@ext1.ext1|paired_diff_calibrated|aware|payload20|chatterbox|P4a\endcsname{8.8}
\expandafter\def\csname cvd@ext1.ext1|paired_diff_calibrated|aware|payload20|chatterbox|P4a\endcsname{300}
\expandafter\def\csname cv@ext1.ext1|paired_diff_calibrated|aware|payload20|chatterbox|P4a+A\endcsname{-10.7}
\expandafter\def\csname cvlo@ext1.ext1|paired_diff_calibrated|aware|payload20|chatterbox|P4a+A\endcsname{-18.4}
\expandafter\def\csname cvhi@ext1.ext1|paired_diff_calibrated|aware|payload20|chatterbox|P4a+A\endcsname{-3.0}
\expandafter\def\csname cvd@ext1.ext1|paired_diff_calibrated|aware|payload20|chatterbox|P4a+A\endcsname{300}
\expandafter\def\csname cv@ext1.ext1|paired_diff_calibrated|aware|payload20|cosyvoice2|C0\endcsname{0.0}
\expandafter\def\csname cvlo@ext1.ext1|paired_diff_calibrated|aware|payload20|cosyvoice2|C0\endcsname{0.0}
\expandafter\def\csname cvhi@ext1.ext1|paired_diff_calibrated|aware|payload20|cosyvoice2|C0\endcsname{0.0}
\expandafter\def\csname cvd@ext1.ext1|paired_diff_calibrated|aware|payload20|cosyvoice2|C0\endcsname{300}
\expandafter\def\csname cv@ext1.ext1|paired_diff_calibrated|aware|payload20|cosyvoice2|P1\endcsname{0.7}
\expandafter\def\csname cvlo@ext1.ext1|paired_diff_calibrated|aware|payload20|cosyvoice2|P1\endcsname{-5.0}
\expandafter\def\csname cvhi@ext1.ext1|paired_diff_calibrated|aware|payload20|cosyvoice2|P1\endcsname{5.9}
\expandafter\def\csname cvd@ext1.ext1|paired_diff_calibrated|aware|payload20|cosyvoice2|P1\endcsname{300}
\expandafter\def\csname cv@ext1.ext1|paired_diff_calibrated|aware|payload20|cosyvoice2|P1+A\endcsname{4.3}
\expandafter\def\csname cvlo@ext1.ext1|paired_diff_calibrated|aware|payload20|cosyvoice2|P1+A\endcsname{-0.7}
\expandafter\def\csname cvhi@ext1.ext1|paired_diff_calibrated|aware|payload20|cosyvoice2|P1+A\endcsname{9.1}
\expandafter\def\csname cvd@ext1.ext1|paired_diff_calibrated|aware|payload20|cosyvoice2|P1+A\endcsname{300}
\expandafter\def\csname cv@ext1.ext1|paired_diff_calibrated|aware|payload20|cosyvoice2|P2\endcsname{4.7}
\expandafter\def\csname cvlo@ext1.ext1|paired_diff_calibrated|aware|payload20|cosyvoice2|P2\endcsname{-1.3}
\expandafter\def\csname cvhi@ext1.ext1|paired_diff_calibrated|aware|payload20|cosyvoice2|P2\endcsname{10.8}
\expandafter\def\csname cvd@ext1.ext1|paired_diff_calibrated|aware|payload20|cosyvoice2|P2\endcsname{300}
\expandafter\def\csname cv@ext1.ext1|paired_diff_calibrated|aware|payload20|cosyvoice2|P2+A\endcsname{4.0}
\expandafter\def\csname cvlo@ext1.ext1|paired_diff_calibrated|aware|payload20|cosyvoice2|P2+A\endcsname{-3.0}
\expandafter\def\csname cvhi@ext1.ext1|paired_diff_calibrated|aware|payload20|cosyvoice2|P2+A\endcsname{10.8}
\expandafter\def\csname cvd@ext1.ext1|paired_diff_calibrated|aware|payload20|cosyvoice2|P2+A\endcsname{300}
\expandafter\def\csname cv@ext1.ext1|paired_diff_calibrated|aware|payload20|cosyvoice2|P3\endcsname{-4.0}
\expandafter\def\csname cvlo@ext1.ext1|paired_diff_calibrated|aware|payload20|cosyvoice2|P3\endcsname{-8.6}
\expandafter\def\csname cvhi@ext1.ext1|paired_diff_calibrated|aware|payload20|cosyvoice2|P3\endcsname{0.4}
\expandafter\def\csname cvd@ext1.ext1|paired_diff_calibrated|aware|payload20|cosyvoice2|P3\endcsname{300}
\expandafter\def\csname cv@ext1.ext1|paired_diff_calibrated|aware|payload20|cosyvoice2|P3+A\endcsname{-1.3}
\expandafter\def\csname cvlo@ext1.ext1|paired_diff_calibrated|aware|payload20|cosyvoice2|P3+A\endcsname{-8.7}
\expandafter\def\csname cvhi@ext1.ext1|paired_diff_calibrated|aware|payload20|cosyvoice2|P3+A\endcsname{6.4}
\expandafter\def\csname cvd@ext1.ext1|paired_diff_calibrated|aware|payload20|cosyvoice2|P3+A\endcsname{300}
\expandafter\def\csname cv@ext1.ext1|paired_diff_calibrated|aware|payload20|cosyvoice2|P4a\endcsname{-2.0}
\expandafter\def\csname cvlo@ext1.ext1|paired_diff_calibrated|aware|payload20|cosyvoice2|P4a\endcsname{-9.6}
\expandafter\def\csname cvhi@ext1.ext1|paired_diff_calibrated|aware|payload20|cosyvoice2|P4a\endcsname{6.1}
\expandafter\def\csname cvd@ext1.ext1|paired_diff_calibrated|aware|payload20|cosyvoice2|P4a\endcsname{300}
\expandafter\def\csname cv@ext1.ext1|paired_diff_calibrated|aware|payload20|cosyvoice2|P4a+A\endcsname{-10.7}
\expandafter\def\csname cvlo@ext1.ext1|paired_diff_calibrated|aware|payload20|cosyvoice2|P4a+A\endcsname{-19.2}
\expandafter\def\csname cvhi@ext1.ext1|paired_diff_calibrated|aware|payload20|cosyvoice2|P4a+A\endcsname{-2.6}
\expandafter\def\csname cvd@ext1.ext1|paired_diff_calibrated|aware|payload20|cosyvoice2|P4a+A\endcsname{300}
\expandafter\def\csname cv@ext1.ext1|paired_diff_calibrated|aware|payload20|f5tts|C0\endcsname{0.0}
\expandafter\def\csname cvlo@ext1.ext1|paired_diff_calibrated|aware|payload20|f5tts|C0\endcsname{0.0}
\expandafter\def\csname cvhi@ext1.ext1|paired_diff_calibrated|aware|payload20|f5tts|C0\endcsname{0.0}
\expandafter\def\csname cvd@ext1.ext1|paired_diff_calibrated|aware|payload20|f5tts|C0\endcsname{298}
\expandafter\def\csname cv@ext1.ext1|paired_diff_calibrated|aware|payload20|f5tts|P1\endcsname{0.0}
\expandafter\def\csname cvlo@ext1.ext1|paired_diff_calibrated|aware|payload20|f5tts|P1\endcsname{-5.3}
\expandafter\def\csname cvhi@ext1.ext1|paired_diff_calibrated|aware|payload20|f5tts|P1\endcsname{5.4}
\expandafter\def\csname cvd@ext1.ext1|paired_diff_calibrated|aware|payload20|f5tts|P1\endcsname{298}
\expandafter\def\csname cv@ext1.ext1|paired_diff_calibrated|aware|payload20|f5tts|P1+A\endcsname{-4.7}
\expandafter\def\csname cvlo@ext1.ext1|paired_diff_calibrated|aware|payload20|f5tts|P1+A\endcsname{-10.7}
\expandafter\def\csname cvhi@ext1.ext1|paired_diff_calibrated|aware|payload20|f5tts|P1+A\endcsname{1.3}
\expandafter\def\csname cvd@ext1.ext1|paired_diff_calibrated|aware|payload20|f5tts|P1+A\endcsname{298}
\expandafter\def\csname cv@ext1.ext1|paired_diff_calibrated|aware|payload20|f5tts|P2\endcsname{2.7}
\expandafter\def\csname cvlo@ext1.ext1|paired_diff_calibrated|aware|payload20|f5tts|P2\endcsname{-4.1}
\expandafter\def\csname cvhi@ext1.ext1|paired_diff_calibrated|aware|payload20|f5tts|P2\endcsname{9.2}
\expandafter\def\csname cvd@ext1.ext1|paired_diff_calibrated|aware|payload20|f5tts|P2\endcsname{298}
\expandafter\def\csname cv@ext1.ext1|paired_diff_calibrated|aware|payload20|f5tts|P2+A\endcsname{-5.0}
\expandafter\def\csname cvlo@ext1.ext1|paired_diff_calibrated|aware|payload20|f5tts|P2+A\endcsname{-12.5}
\expandafter\def\csname cvhi@ext1.ext1|paired_diff_calibrated|aware|payload20|f5tts|P2+A\endcsname{2.0}
\expandafter\def\csname cvd@ext1.ext1|paired_diff_calibrated|aware|payload20|f5tts|P2+A\endcsname{298}
\expandafter\def\csname cv@ext1.ext1|paired_diff_calibrated|aware|payload20|f5tts|P3\endcsname{-8.1}
\expandafter\def\csname cvlo@ext1.ext1|paired_diff_calibrated|aware|payload20|f5tts|P3\endcsname{-13.1}
\expandafter\def\csname cvhi@ext1.ext1|paired_diff_calibrated|aware|payload20|f5tts|P3\endcsname{-2.8}
\expandafter\def\csname cvd@ext1.ext1|paired_diff_calibrated|aware|payload20|f5tts|P3\endcsname{298}
\expandafter\def\csname cv@ext1.ext1|paired_diff_calibrated|aware|payload20|f5tts|P3+A\endcsname{-7.7}
\expandafter\def\csname cvlo@ext1.ext1|paired_diff_calibrated|aware|payload20|f5tts|P3+A\endcsname{-14.7}
\expandafter\def\csname cvhi@ext1.ext1|paired_diff_calibrated|aware|payload20|f5tts|P3+A\endcsname{0.0}
\expandafter\def\csname cvd@ext1.ext1|paired_diff_calibrated|aware|payload20|f5tts|P3+A\endcsname{298}
\expandafter\def\csname cv@ext1.ext1|paired_diff_calibrated|aware|payload20|f5tts|P4a\endcsname{-1.0}
\expandafter\def\csname cvlo@ext1.ext1|paired_diff_calibrated|aware|payload20|f5tts|P4a\endcsname{-8.8}
\expandafter\def\csname cvhi@ext1.ext1|paired_diff_calibrated|aware|payload20|f5tts|P4a\endcsname{6.8}
\expandafter\def\csname cvd@ext1.ext1|paired_diff_calibrated|aware|payload20|f5tts|P4a\endcsname{298}
\expandafter\def\csname cv@ext1.ext1|paired_diff_calibrated|aware|payload20|f5tts|P4a+A\endcsname{-10.1}
\expandafter\def\csname cvlo@ext1.ext1|paired_diff_calibrated|aware|payload20|f5tts|P4a+A\endcsname{-16.7}
\expandafter\def\csname cvhi@ext1.ext1|paired_diff_calibrated|aware|payload20|f5tts|P4a+A\endcsname{-3.3}
\expandafter\def\csname cvd@ext1.ext1|paired_diff_calibrated|aware|payload20|f5tts|P4a+A\endcsname{298}
\expandafter\def\csname cv@ext1.ext1|paired_diff_calibrated|aware|presence|chatterbox|C0\endcsname{0.0}
\expandafter\def\csname cvlo@ext1.ext1|paired_diff_calibrated|aware|presence|chatterbox|C0\endcsname{0.0}
\expandafter\def\csname cvhi@ext1.ext1|paired_diff_calibrated|aware|presence|chatterbox|C0\endcsname{0.0}
\expandafter\def\csname cvd@ext1.ext1|paired_diff_calibrated|aware|presence|chatterbox|C0\endcsname{300}
\expandafter\def\csname cv@ext1.ext1|paired_diff_calibrated|aware|presence|chatterbox|P1\endcsname{2.0}
\expandafter\def\csname cvlo@ext1.ext1|paired_diff_calibrated|aware|presence|chatterbox|P1\endcsname{-4.0}
\expandafter\def\csname cvhi@ext1.ext1|paired_diff_calibrated|aware|presence|chatterbox|P1\endcsname{7.7}
\expandafter\def\csname cvd@ext1.ext1|paired_diff_calibrated|aware|presence|chatterbox|P1\endcsname{300}
\expandafter\def\csname cv@ext1.ext1|paired_diff_calibrated|aware|presence|chatterbox|P1+A\endcsname{0.7}
\expandafter\def\csname cvlo@ext1.ext1|paired_diff_calibrated|aware|presence|chatterbox|P1+A\endcsname{-7.0}
\expandafter\def\csname cvhi@ext1.ext1|paired_diff_calibrated|aware|presence|chatterbox|P1+A\endcsname{8.0}
\expandafter\def\csname cvd@ext1.ext1|paired_diff_calibrated|aware|presence|chatterbox|P1+A\endcsname{300}
\expandafter\def\csname cv@ext1.ext1|paired_diff_calibrated|aware|presence|chatterbox|P2\endcsname{3.0}
\expandafter\def\csname cvlo@ext1.ext1|paired_diff_calibrated|aware|presence|chatterbox|P2\endcsname{-5.0}
\expandafter\def\csname cvhi@ext1.ext1|paired_diff_calibrated|aware|presence|chatterbox|P2\endcsname{10.9}
\expandafter\def\csname cvd@ext1.ext1|paired_diff_calibrated|aware|presence|chatterbox|P2\endcsname{300}
\expandafter\def\csname cv@ext1.ext1|paired_diff_calibrated|aware|presence|chatterbox|P2+A\endcsname{1.7}
\expandafter\def\csname cvlo@ext1.ext1|paired_diff_calibrated|aware|presence|chatterbox|P2+A\endcsname{-5.4}
\expandafter\def\csname cvhi@ext1.ext1|paired_diff_calibrated|aware|presence|chatterbox|P2+A\endcsname{8.9}
\expandafter\def\csname cvd@ext1.ext1|paired_diff_calibrated|aware|presence|chatterbox|P2+A\endcsname{300}
\expandafter\def\csname cv@ext1.ext1|paired_diff_calibrated|aware|presence|chatterbox|P3\endcsname{-5.3}
\expandafter\def\csname cvlo@ext1.ext1|paired_diff_calibrated|aware|presence|chatterbox|P3\endcsname{-12.8}
\expandafter\def\csname cvhi@ext1.ext1|paired_diff_calibrated|aware|presence|chatterbox|P3\endcsname{2.3}
\expandafter\def\csname cvd@ext1.ext1|paired_diff_calibrated|aware|presence|chatterbox|P3\endcsname{300}
\expandafter\def\csname cv@ext1.ext1|paired_diff_calibrated|aware|presence|chatterbox|P3+A\endcsname{-8.0}
\expandafter\def\csname cvlo@ext1.ext1|paired_diff_calibrated|aware|presence|chatterbox|P3+A\endcsname{-15.8}
\expandafter\def\csname cvhi@ext1.ext1|paired_diff_calibrated|aware|presence|chatterbox|P3+A\endcsname{-0.3}
\expandafter\def\csname cvd@ext1.ext1|paired_diff_calibrated|aware|presence|chatterbox|P3+A\endcsname{300}
\expandafter\def\csname cv@ext1.ext1|paired_diff_calibrated|aware|presence|chatterbox|P4a\endcsname{-6.0}
\expandafter\def\csname cvlo@ext1.ext1|paired_diff_calibrated|aware|presence|chatterbox|P4a\endcsname{-10.5}
\expandafter\def\csname cvhi@ext1.ext1|paired_diff_calibrated|aware|presence|chatterbox|P4a\endcsname{-2.0}
\expandafter\def\csname cvd@ext1.ext1|paired_diff_calibrated|aware|presence|chatterbox|P4a\endcsname{300}
\expandafter\def\csname cv@ext1.ext1|paired_diff_calibrated|aware|presence|chatterbox|P4a+A\endcsname{-8.3}
\expandafter\def\csname cvlo@ext1.ext1|paired_diff_calibrated|aware|presence|chatterbox|P4a+A\endcsname{-13.4}
\expandafter\def\csname cvhi@ext1.ext1|paired_diff_calibrated|aware|presence|chatterbox|P4a+A\endcsname{-3.3}
\expandafter\def\csname cvd@ext1.ext1|paired_diff_calibrated|aware|presence|chatterbox|P4a+A\endcsname{300}
\expandafter\def\csname cv@ext1.ext1|paired_diff_calibrated|aware|presence|cosyvoice2|C0\endcsname{0.0}
\expandafter\def\csname cvlo@ext1.ext1|paired_diff_calibrated|aware|presence|cosyvoice2|C0\endcsname{0.0}
\expandafter\def\csname cvhi@ext1.ext1|paired_diff_calibrated|aware|presence|cosyvoice2|C0\endcsname{0.0}
\expandafter\def\csname cvd@ext1.ext1|paired_diff_calibrated|aware|presence|cosyvoice2|C0\endcsname{300}
\expandafter\def\csname cv@ext1.ext1|paired_diff_calibrated|aware|presence|cosyvoice2|P1\endcsname{7.0}
\expandafter\def\csname cvlo@ext1.ext1|paired_diff_calibrated|aware|presence|cosyvoice2|P1\endcsname{1.0}
\expandafter\def\csname cvhi@ext1.ext1|paired_diff_calibrated|aware|presence|cosyvoice2|P1\endcsname{12.7}
\expandafter\def\csname cvd@ext1.ext1|paired_diff_calibrated|aware|presence|cosyvoice2|P1\endcsname{300}
\expandafter\def\csname cv@ext1.ext1|paired_diff_calibrated|aware|presence|cosyvoice2|P1+A\endcsname{9.7}
\expandafter\def\csname cvlo@ext1.ext1|paired_diff_calibrated|aware|presence|cosyvoice2|P1+A\endcsname{3.3}
\expandafter\def\csname cvhi@ext1.ext1|paired_diff_calibrated|aware|presence|cosyvoice2|P1+A\endcsname{16.0}
\expandafter\def\csname cvd@ext1.ext1|paired_diff_calibrated|aware|presence|cosyvoice2|P1+A\endcsname{300}
\expandafter\def\csname cv@ext1.ext1|paired_diff_calibrated|aware|presence|cosyvoice2|P2\endcsname{7.3}
\expandafter\def\csname cvlo@ext1.ext1|paired_diff_calibrated|aware|presence|cosyvoice2|P2\endcsname{-1.0}
\expandafter\def\csname cvhi@ext1.ext1|paired_diff_calibrated|aware|presence|cosyvoice2|P2\endcsname{15.3}
\expandafter\def\csname cvd@ext1.ext1|paired_diff_calibrated|aware|presence|cosyvoice2|P2\endcsname{300}
\expandafter\def\csname cv@ext1.ext1|paired_diff_calibrated|aware|presence|cosyvoice2|P2+A\endcsname{8.0}
\expandafter\def\csname cvlo@ext1.ext1|paired_diff_calibrated|aware|presence|cosyvoice2|P2+A\endcsname{-0.7}
\expandafter\def\csname cvhi@ext1.ext1|paired_diff_calibrated|aware|presence|cosyvoice2|P2+A\endcsname{17.0}
\expandafter\def\csname cvd@ext1.ext1|paired_diff_calibrated|aware|presence|cosyvoice2|P2+A\endcsname{300}
\expandafter\def\csname cv@ext1.ext1|paired_diff_calibrated|aware|presence|cosyvoice2|P3\endcsname{-7.3}
\expandafter\def\csname cvlo@ext1.ext1|paired_diff_calibrated|aware|presence|cosyvoice2|P3\endcsname{-16.0}
\expandafter\def\csname cvhi@ext1.ext1|paired_diff_calibrated|aware|presence|cosyvoice2|P3\endcsname{1.3}
\expandafter\def\csname cvd@ext1.ext1|paired_diff_calibrated|aware|presence|cosyvoice2|P3\endcsname{300}
\expandafter\def\csname cv@ext1.ext1|paired_diff_calibrated|aware|presence|cosyvoice2|P3+A\endcsname{-4.7}
\expandafter\def\csname cvlo@ext1.ext1|paired_diff_calibrated|aware|presence|cosyvoice2|P3+A\endcsname{-13.6}
\expandafter\def\csname cvhi@ext1.ext1|paired_diff_calibrated|aware|presence|cosyvoice2|P3+A\endcsname{4.1}
\expandafter\def\csname cvd@ext1.ext1|paired_diff_calibrated|aware|presence|cosyvoice2|P3+A\endcsname{300}
\expandafter\def\csname cv@ext1.ext1|paired_diff_calibrated|aware|presence|cosyvoice2|P4a\endcsname{-4.3}
\expandafter\def\csname cvlo@ext1.ext1|paired_diff_calibrated|aware|presence|cosyvoice2|P4a\endcsname{-10.0}
\expandafter\def\csname cvhi@ext1.ext1|paired_diff_calibrated|aware|presence|cosyvoice2|P4a\endcsname{1.0}
\expandafter\def\csname cvd@ext1.ext1|paired_diff_calibrated|aware|presence|cosyvoice2|P4a\endcsname{300}
\expandafter\def\csname cv@ext1.ext1|paired_diff_calibrated|aware|presence|cosyvoice2|P4a+A\endcsname{-7.3}
\expandafter\def\csname cvlo@ext1.ext1|paired_diff_calibrated|aware|presence|cosyvoice2|P4a+A\endcsname{-13.5}
\expandafter\def\csname cvhi@ext1.ext1|paired_diff_calibrated|aware|presence|cosyvoice2|P4a+A\endcsname{-1.4}
\expandafter\def\csname cvd@ext1.ext1|paired_diff_calibrated|aware|presence|cosyvoice2|P4a+A\endcsname{300}
\expandafter\def\csname cv@ext1.ext1|paired_diff_calibrated|aware|presence|f5tts|C0\endcsname{0.0}
\expandafter\def\csname cvlo@ext1.ext1|paired_diff_calibrated|aware|presence|f5tts|C0\endcsname{0.0}
\expandafter\def\csname cvhi@ext1.ext1|paired_diff_calibrated|aware|presence|f5tts|C0\endcsname{0.0}
\expandafter\def\csname cvd@ext1.ext1|paired_diff_calibrated|aware|presence|f5tts|C0\endcsname{298}
\expandafter\def\csname cv@ext1.ext1|paired_diff_calibrated|aware|presence|f5tts|P1\endcsname{0.0}
\expandafter\def\csname cvlo@ext1.ext1|paired_diff_calibrated|aware|presence|f5tts|P1\endcsname{-6.0}
\expandafter\def\csname cvhi@ext1.ext1|paired_diff_calibrated|aware|presence|f5tts|P1\endcsname{6.1}
\expandafter\def\csname cvd@ext1.ext1|paired_diff_calibrated|aware|presence|f5tts|P1\endcsname{298}
\expandafter\def\csname cv@ext1.ext1|paired_diff_calibrated|aware|presence|f5tts|P1+A\endcsname{-4.7}
\expandafter\def\csname cvlo@ext1.ext1|paired_diff_calibrated|aware|presence|f5tts|P1+A\endcsname{-10.8}
\expandafter\def\csname cvhi@ext1.ext1|paired_diff_calibrated|aware|presence|f5tts|P1+A\endcsname{1.4}
\expandafter\def\csname cvd@ext1.ext1|paired_diff_calibrated|aware|presence|f5tts|P1+A\endcsname{298}
\expandafter\def\csname cv@ext1.ext1|paired_diff_calibrated|aware|presence|f5tts|P2\endcsname{-1.3}
\expandafter\def\csname cvlo@ext1.ext1|paired_diff_calibrated|aware|presence|f5tts|P2\endcsname{-9.5}
\expandafter\def\csname cvhi@ext1.ext1|paired_diff_calibrated|aware|presence|f5tts|P2\endcsname{6.8}
\expandafter\def\csname cvd@ext1.ext1|paired_diff_calibrated|aware|presence|f5tts|P2\endcsname{298}
\expandafter\def\csname cv@ext1.ext1|paired_diff_calibrated|aware|presence|f5tts|P2+A\endcsname{-6.7}
\expandafter\def\csname cvlo@ext1.ext1|paired_diff_calibrated|aware|presence|f5tts|P2+A\endcsname{-14.7}
\expandafter\def\csname cvhi@ext1.ext1|paired_diff_calibrated|aware|presence|f5tts|P2+A\endcsname{1.0}
\expandafter\def\csname cvd@ext1.ext1|paired_diff_calibrated|aware|presence|f5tts|P2+A\endcsname{298}
\expandafter\def\csname cv@ext1.ext1|paired_diff_calibrated|aware|presence|f5tts|P3\endcsname{-13.8}
\expandafter\def\csname cvlo@ext1.ext1|paired_diff_calibrated|aware|presence|f5tts|P3\endcsname{-21.5}
\expandafter\def\csname cvhi@ext1.ext1|paired_diff_calibrated|aware|presence|f5tts|P3\endcsname{-5.7}
\expandafter\def\csname cvd@ext1.ext1|paired_diff_calibrated|aware|presence|f5tts|P3\endcsname{298}
\expandafter\def\csname cv@ext1.ext1|paired_diff_calibrated|aware|presence|f5tts|P3+A\endcsname{-15.1}
\expandafter\def\csname cvlo@ext1.ext1|paired_diff_calibrated|aware|presence|f5tts|P3+A\endcsname{-23.2}
\expandafter\def\csname cvhi@ext1.ext1|paired_diff_calibrated|aware|presence|f5tts|P3+A\endcsname{-6.7}
\expandafter\def\csname cvd@ext1.ext1|paired_diff_calibrated|aware|presence|f5tts|P3+A\endcsname{298}
\expandafter\def\csname cv@ext1.ext1|paired_diff_calibrated|aware|presence|f5tts|P4a\endcsname{-6.0}
\expandafter\def\csname cvlo@ext1.ext1|paired_diff_calibrated|aware|presence|f5tts|P4a\endcsname{-11.3}
\expandafter\def\csname cvhi@ext1.ext1|paired_diff_calibrated|aware|presence|f5tts|P4a\endcsname{-1.0}
\expandafter\def\csname cvd@ext1.ext1|paired_diff_calibrated|aware|presence|f5tts|P4a\endcsname{298}
\expandafter\def\csname cv@ext1.ext1|paired_diff_calibrated|aware|presence|f5tts|P4a+A\endcsname{-10.1}
\expandafter\def\csname cvlo@ext1.ext1|paired_diff_calibrated|aware|presence|f5tts|P4a+A\endcsname{-15.7}
\expandafter\def\csname cvhi@ext1.ext1|paired_diff_calibrated|aware|presence|f5tts|P4a+A\endcsname{-4.4}
\expandafter\def\csname cvd@ext1.ext1|paired_diff_calibrated|aware|presence|f5tts|P4a+A\endcsname{298}
\expandafter\def\csname cv@ext1.ext1|paired_diff_calibrated|craw|payload10|chatterbox|C0\endcsname{0.0}
\expandafter\def\csname cvlo@ext1.ext1|paired_diff_calibrated|craw|payload10|chatterbox|C0\endcsname{0.0}
\expandafter\def\csname cvhi@ext1.ext1|paired_diff_calibrated|craw|payload10|chatterbox|C0\endcsname{0.0}
\expandafter\def\csname cvd@ext1.ext1|paired_diff_calibrated|craw|payload10|chatterbox|C0\endcsname{300}
\expandafter\def\csname cv@ext1.ext1|paired_diff_calibrated|craw|payload10|chatterbox|P1\endcsname{0.0}
\expandafter\def\csname cvlo@ext1.ext1|paired_diff_calibrated|craw|payload10|chatterbox|P1\endcsname{0.0}
\expandafter\def\csname cvhi@ext1.ext1|paired_diff_calibrated|craw|payload10|chatterbox|P1\endcsname{0.0}
\expandafter\def\csname cvd@ext1.ext1|paired_diff_calibrated|craw|payload10|chatterbox|P1\endcsname{300}
\expandafter\def\csname cv@ext1.ext1|paired_diff_calibrated|craw|payload10|chatterbox|P1+A\endcsname{0.0}
\expandafter\def\csname cvlo@ext1.ext1|paired_diff_calibrated|craw|payload10|chatterbox|P1+A\endcsname{0.0}
\expandafter\def\csname cvhi@ext1.ext1|paired_diff_calibrated|craw|payload10|chatterbox|P1+A\endcsname{0.0}
\expandafter\def\csname cvd@ext1.ext1|paired_diff_calibrated|craw|payload10|chatterbox|P1+A\endcsname{300}
\expandafter\def\csname cv@ext1.ext1|paired_diff_calibrated|craw|payload10|chatterbox|P2\endcsname{0.0}
\expandafter\def\csname cvlo@ext1.ext1|paired_diff_calibrated|craw|payload10|chatterbox|P2\endcsname{0.0}
\expandafter\def\csname cvhi@ext1.ext1|paired_diff_calibrated|craw|payload10|chatterbox|P2\endcsname{0.0}
\expandafter\def\csname cvd@ext1.ext1|paired_diff_calibrated|craw|payload10|chatterbox|P2\endcsname{300}
\expandafter\def\csname cv@ext1.ext1|paired_diff_calibrated|craw|payload10|chatterbox|P2+A\endcsname{0.0}
\expandafter\def\csname cvlo@ext1.ext1|paired_diff_calibrated|craw|payload10|chatterbox|P2+A\endcsname{0.0}
\expandafter\def\csname cvhi@ext1.ext1|paired_diff_calibrated|craw|payload10|chatterbox|P2+A\endcsname{0.0}
\expandafter\def\csname cvd@ext1.ext1|paired_diff_calibrated|craw|payload10|chatterbox|P2+A\endcsname{300}
\expandafter\def\csname cv@ext1.ext1|paired_diff_calibrated|craw|payload10|chatterbox|P3\endcsname{0.0}
\expandafter\def\csname cvlo@ext1.ext1|paired_diff_calibrated|craw|payload10|chatterbox|P3\endcsname{0.0}
\expandafter\def\csname cvhi@ext1.ext1|paired_diff_calibrated|craw|payload10|chatterbox|P3\endcsname{0.0}
\expandafter\def\csname cvd@ext1.ext1|paired_diff_calibrated|craw|payload10|chatterbox|P3\endcsname{300}
\expandafter\def\csname cv@ext1.ext1|paired_diff_calibrated|craw|payload10|chatterbox|P3+A\endcsname{0.0}
\expandafter\def\csname cvlo@ext1.ext1|paired_diff_calibrated|craw|payload10|chatterbox|P3+A\endcsname{0.0}
\expandafter\def\csname cvhi@ext1.ext1|paired_diff_calibrated|craw|payload10|chatterbox|P3+A\endcsname{0.0}
\expandafter\def\csname cvd@ext1.ext1|paired_diff_calibrated|craw|payload10|chatterbox|P3+A\endcsname{300}
\expandafter\def\csname cv@ext1.ext1|paired_diff_calibrated|craw|payload10|chatterbox|P4a\endcsname{1.7}
\expandafter\def\csname cvlo@ext1.ext1|paired_diff_calibrated|craw|payload10|chatterbox|P4a\endcsname{0.0}
\expandafter\def\csname cvhi@ext1.ext1|paired_diff_calibrated|craw|payload10|chatterbox|P4a\endcsname{3.4}
\expandafter\def\csname cvd@ext1.ext1|paired_diff_calibrated|craw|payload10|chatterbox|P4a\endcsname{300}
\expandafter\def\csname cv@ext1.ext1|paired_diff_calibrated|craw|payload10|chatterbox|P4a+A\endcsname{-0.7}
\expandafter\def\csname cvlo@ext1.ext1|paired_diff_calibrated|craw|payload10|chatterbox|P4a+A\endcsname{-2.7}
\expandafter\def\csname cvhi@ext1.ext1|paired_diff_calibrated|craw|payload10|chatterbox|P4a+A\endcsname{1.0}
\expandafter\def\csname cvd@ext1.ext1|paired_diff_calibrated|craw|payload10|chatterbox|P4a+A\endcsname{300}
\expandafter\def\csname cv@ext1.ext1|paired_diff_calibrated|craw|payload10|cosyvoice2|C0\endcsname{0.0}
\expandafter\def\csname cvlo@ext1.ext1|paired_diff_calibrated|craw|payload10|cosyvoice2|C0\endcsname{0.0}
\expandafter\def\csname cvhi@ext1.ext1|paired_diff_calibrated|craw|payload10|cosyvoice2|C0\endcsname{0.0}
\expandafter\def\csname cvd@ext1.ext1|paired_diff_calibrated|craw|payload10|cosyvoice2|C0\endcsname{300}
\expandafter\def\csname cv@ext1.ext1|paired_diff_calibrated|craw|payload10|cosyvoice2|P1\endcsname{0.0}
\expandafter\def\csname cvlo@ext1.ext1|paired_diff_calibrated|craw|payload10|cosyvoice2|P1\endcsname{0.0}
\expandafter\def\csname cvhi@ext1.ext1|paired_diff_calibrated|craw|payload10|cosyvoice2|P1\endcsname{0.0}
\expandafter\def\csname cvd@ext1.ext1|paired_diff_calibrated|craw|payload10|cosyvoice2|P1\endcsname{300}
\expandafter\def\csname cv@ext1.ext1|paired_diff_calibrated|craw|payload10|cosyvoice2|P1+A\endcsname{0.0}
\expandafter\def\csname cvlo@ext1.ext1|paired_diff_calibrated|craw|payload10|cosyvoice2|P1+A\endcsname{0.0}
\expandafter\def\csname cvhi@ext1.ext1|paired_diff_calibrated|craw|payload10|cosyvoice2|P1+A\endcsname{0.0}
\expandafter\def\csname cvd@ext1.ext1|paired_diff_calibrated|craw|payload10|cosyvoice2|P1+A\endcsname{300}
\expandafter\def\csname cv@ext1.ext1|paired_diff_calibrated|craw|payload10|cosyvoice2|P2\endcsname{0.0}
\expandafter\def\csname cvlo@ext1.ext1|paired_diff_calibrated|craw|payload10|cosyvoice2|P2\endcsname{0.0}
\expandafter\def\csname cvhi@ext1.ext1|paired_diff_calibrated|craw|payload10|cosyvoice2|P2\endcsname{0.0}
\expandafter\def\csname cvd@ext1.ext1|paired_diff_calibrated|craw|payload10|cosyvoice2|P2\endcsname{300}
\expandafter\def\csname cv@ext1.ext1|paired_diff_calibrated|craw|payload10|cosyvoice2|P2+A\endcsname{0.0}
\expandafter\def\csname cvlo@ext1.ext1|paired_diff_calibrated|craw|payload10|cosyvoice2|P2+A\endcsname{0.0}
\expandafter\def\csname cvhi@ext1.ext1|paired_diff_calibrated|craw|payload10|cosyvoice2|P2+A\endcsname{0.0}
\expandafter\def\csname cvd@ext1.ext1|paired_diff_calibrated|craw|payload10|cosyvoice2|P2+A\endcsname{300}
\expandafter\def\csname cv@ext1.ext1|paired_diff_calibrated|craw|payload10|cosyvoice2|P3\endcsname{0.0}
\expandafter\def\csname cvlo@ext1.ext1|paired_diff_calibrated|craw|payload10|cosyvoice2|P3\endcsname{0.0}
\expandafter\def\csname cvhi@ext1.ext1|paired_diff_calibrated|craw|payload10|cosyvoice2|P3\endcsname{0.0}
\expandafter\def\csname cvd@ext1.ext1|paired_diff_calibrated|craw|payload10|cosyvoice2|P3\endcsname{300}
\expandafter\def\csname cv@ext1.ext1|paired_diff_calibrated|craw|payload10|cosyvoice2|P3+A\endcsname{0.0}
\expandafter\def\csname cvlo@ext1.ext1|paired_diff_calibrated|craw|payload10|cosyvoice2|P3+A\endcsname{0.0}
\expandafter\def\csname cvhi@ext1.ext1|paired_diff_calibrated|craw|payload10|cosyvoice2|P3+A\endcsname{0.0}
\expandafter\def\csname cvd@ext1.ext1|paired_diff_calibrated|craw|payload10|cosyvoice2|P3+A\endcsname{300}
\expandafter\def\csname cv@ext1.ext1|paired_diff_calibrated|craw|payload10|cosyvoice2|P4a\endcsname{1.0}
\expandafter\def\csname cvlo@ext1.ext1|paired_diff_calibrated|craw|payload10|cosyvoice2|P4a\endcsname{-1.0}
\expandafter\def\csname cvhi@ext1.ext1|paired_diff_calibrated|craw|payload10|cosyvoice2|P4a\endcsname{3.0}
\expandafter\def\csname cvd@ext1.ext1|paired_diff_calibrated|craw|payload10|cosyvoice2|P4a\endcsname{300}
\expandafter\def\csname cv@ext1.ext1|paired_diff_calibrated|craw|payload10|cosyvoice2|P4a+A\endcsname{0.0}
\expandafter\def\csname cvlo@ext1.ext1|paired_diff_calibrated|craw|payload10|cosyvoice2|P4a+A\endcsname{-1.7}
\expandafter\def\csname cvhi@ext1.ext1|paired_diff_calibrated|craw|payload10|cosyvoice2|P4a+A\endcsname{1.7}
\expandafter\def\csname cvd@ext1.ext1|paired_diff_calibrated|craw|payload10|cosyvoice2|P4a+A\endcsname{300}
\expandafter\def\csname cv@ext1.ext1|paired_diff_calibrated|craw|payload10|f5tts|C0\endcsname{0.0}
\expandafter\def\csname cvlo@ext1.ext1|paired_diff_calibrated|craw|payload10|f5tts|C0\endcsname{0.0}
\expandafter\def\csname cvhi@ext1.ext1|paired_diff_calibrated|craw|payload10|f5tts|C0\endcsname{0.0}
\expandafter\def\csname cvd@ext1.ext1|paired_diff_calibrated|craw|payload10|f5tts|C0\endcsname{298}
\expandafter\def\csname cv@ext1.ext1|paired_diff_calibrated|craw|payload10|f5tts|P1\endcsname{-0.3}
\expandafter\def\csname cvlo@ext1.ext1|paired_diff_calibrated|craw|payload10|f5tts|P1\endcsname{-1.0}
\expandafter\def\csname cvhi@ext1.ext1|paired_diff_calibrated|craw|payload10|f5tts|P1\endcsname{0.0}
\expandafter\def\csname cvd@ext1.ext1|paired_diff_calibrated|craw|payload10|f5tts|P1\endcsname{298}
\expandafter\def\csname cv@ext1.ext1|paired_diff_calibrated|craw|payload10|f5tts|P1+A\endcsname{0.0}
\expandafter\def\csname cvlo@ext1.ext1|paired_diff_calibrated|craw|payload10|f5tts|P1+A\endcsname{0.0}
\expandafter\def\csname cvhi@ext1.ext1|paired_diff_calibrated|craw|payload10|f5tts|P1+A\endcsname{0.0}
\expandafter\def\csname cvd@ext1.ext1|paired_diff_calibrated|craw|payload10|f5tts|P1+A\endcsname{298}
\expandafter\def\csname cv@ext1.ext1|paired_diff_calibrated|craw|payload10|f5tts|P2\endcsname{0.0}
\expandafter\def\csname cvlo@ext1.ext1|paired_diff_calibrated|craw|payload10|f5tts|P2\endcsname{0.0}
\expandafter\def\csname cvhi@ext1.ext1|paired_diff_calibrated|craw|payload10|f5tts|P2\endcsname{0.0}
\expandafter\def\csname cvd@ext1.ext1|paired_diff_calibrated|craw|payload10|f5tts|P2\endcsname{298}
\expandafter\def\csname cv@ext1.ext1|paired_diff_calibrated|craw|payload10|f5tts|P2+A\endcsname{-0.3}
\expandafter\def\csname cvlo@ext1.ext1|paired_diff_calibrated|craw|payload10|f5tts|P2+A\endcsname{-1.0}
\expandafter\def\csname cvhi@ext1.ext1|paired_diff_calibrated|craw|payload10|f5tts|P2+A\endcsname{0.0}
\expandafter\def\csname cvd@ext1.ext1|paired_diff_calibrated|craw|payload10|f5tts|P2+A\endcsname{298}
\expandafter\def\csname cv@ext1.ext1|paired_diff_calibrated|craw|payload10|f5tts|P3\endcsname{0.0}
\expandafter\def\csname cvlo@ext1.ext1|paired_diff_calibrated|craw|payload10|f5tts|P3\endcsname{0.0}
\expandafter\def\csname cvhi@ext1.ext1|paired_diff_calibrated|craw|payload10|f5tts|P3\endcsname{0.0}
\expandafter\def\csname cvd@ext1.ext1|paired_diff_calibrated|craw|payload10|f5tts|P3\endcsname{298}
\expandafter\def\csname cv@ext1.ext1|paired_diff_calibrated|craw|payload10|f5tts|P3+A\endcsname{0.0}
\expandafter\def\csname cvlo@ext1.ext1|paired_diff_calibrated|craw|payload10|f5tts|P3+A\endcsname{0.0}
\expandafter\def\csname cvhi@ext1.ext1|paired_diff_calibrated|craw|payload10|f5tts|P3+A\endcsname{0.0}
\expandafter\def\csname cvd@ext1.ext1|paired_diff_calibrated|craw|payload10|f5tts|P3+A\endcsname{298}
\expandafter\def\csname cv@ext1.ext1|paired_diff_calibrated|craw|payload10|f5tts|P4a\endcsname{-1.0}
\expandafter\def\csname cvlo@ext1.ext1|paired_diff_calibrated|craw|payload10|f5tts|P4a\endcsname{-3.7}
\expandafter\def\csname cvhi@ext1.ext1|paired_diff_calibrated|craw|payload10|f5tts|P4a\endcsname{1.6}
\expandafter\def\csname cvd@ext1.ext1|paired_diff_calibrated|craw|payload10|f5tts|P4a\endcsname{298}
\expandafter\def\csname cv@ext1.ext1|paired_diff_calibrated|craw|payload10|f5tts|P4a+A\endcsname{-3.0}
\expandafter\def\csname cvlo@ext1.ext1|paired_diff_calibrated|craw|payload10|f5tts|P4a+A\endcsname{-6.0}
\expandafter\def\csname cvhi@ext1.ext1|paired_diff_calibrated|craw|payload10|f5tts|P4a+A\endcsname{-0.3}
\expandafter\def\csname cvd@ext1.ext1|paired_diff_calibrated|craw|payload10|f5tts|P4a+A\endcsname{298}
\expandafter\def\csname cv@ext1.ext1|paired_diff_calibrated|perth|presence|chatterbox|C0\endcsname{1.0}
\expandafter\def\csname cvlo@ext1.ext1|paired_diff_calibrated|perth|presence|chatterbox|C0\endcsname{0.0}
\expandafter\def\csname cvhi@ext1.ext1|paired_diff_calibrated|perth|presence|chatterbox|C0\endcsname{2.7}
\expandafter\def\csname cvd@ext1.ext1|paired_diff_calibrated|perth|presence|chatterbox|C0\endcsname{300}
\expandafter\def\csname cv@ext1.ext1|paired_diff_calibrated|perth|presence|chatterbox|P1\endcsname{13.0}
\expandafter\def\csname cvlo@ext1.ext1|paired_diff_calibrated|perth|presence|chatterbox|P1\endcsname{7.0}
\expandafter\def\csname cvhi@ext1.ext1|paired_diff_calibrated|perth|presence|chatterbox|P1\endcsname{18.9}
\expandafter\def\csname cvd@ext1.ext1|paired_diff_calibrated|perth|presence|chatterbox|P1\endcsname{300}
\expandafter\def\csname cv@ext1.ext1|paired_diff_calibrated|perth|presence|chatterbox|P1+A\endcsname{11.0}
\expandafter\def\csname cvlo@ext1.ext1|paired_diff_calibrated|perth|presence|chatterbox|P1+A\endcsname{4.3}
\expandafter\def\csname cvhi@ext1.ext1|paired_diff_calibrated|perth|presence|chatterbox|P1+A\endcsname{18.3}
\expandafter\def\csname cvd@ext1.ext1|paired_diff_calibrated|perth|presence|chatterbox|P1+A\endcsname{300}
\expandafter\def\csname cv@ext1.ext1|paired_diff_calibrated|perth|presence|chatterbox|P2\endcsname{1.7}
\expandafter\def\csname cvlo@ext1.ext1|paired_diff_calibrated|perth|presence|chatterbox|P2\endcsname{-3.0}
\expandafter\def\csname cvhi@ext1.ext1|paired_diff_calibrated|perth|presence|chatterbox|P2\endcsname{6.7}
\expandafter\def\csname cvd@ext1.ext1|paired_diff_calibrated|perth|presence|chatterbox|P2\endcsname{300}
\expandafter\def\csname cv@ext1.ext1|paired_diff_calibrated|perth|presence|chatterbox|P2+A\endcsname{-9.0}
\expandafter\def\csname cvlo@ext1.ext1|paired_diff_calibrated|perth|presence|chatterbox|P2+A\endcsname{-18.9}
\expandafter\def\csname cvhi@ext1.ext1|paired_diff_calibrated|perth|presence|chatterbox|P2+A\endcsname{1.0}
\expandafter\def\csname cvd@ext1.ext1|paired_diff_calibrated|perth|presence|chatterbox|P2+A\endcsname{300}
\expandafter\def\csname cv@ext1.ext1|paired_diff_calibrated|perth|presence|chatterbox|P3\endcsname{4.7}
\expandafter\def\csname cvlo@ext1.ext1|paired_diff_calibrated|perth|presence|chatterbox|P3\endcsname{-4.3}
\expandafter\def\csname cvhi@ext1.ext1|paired_diff_calibrated|perth|presence|chatterbox|P3\endcsname{13.8}
\expandafter\def\csname cvd@ext1.ext1|paired_diff_calibrated|perth|presence|chatterbox|P3\endcsname{300}
\expandafter\def\csname cv@ext1.ext1|paired_diff_calibrated|perth|presence|chatterbox|P3+A\endcsname{1.3}
\expandafter\def\csname cvlo@ext1.ext1|paired_diff_calibrated|perth|presence|chatterbox|P3+A\endcsname{-8.6}
\expandafter\def\csname cvhi@ext1.ext1|paired_diff_calibrated|perth|presence|chatterbox|P3+A\endcsname{11.4}
\expandafter\def\csname cvd@ext1.ext1|paired_diff_calibrated|perth|presence|chatterbox|P3+A\endcsname{300}
\expandafter\def\csname cv@ext1.ext1|paired_diff_calibrated|perth|presence|chatterbox|P4a\endcsname{-15.3}
\expandafter\def\csname cvlo@ext1.ext1|paired_diff_calibrated|perth|presence|chatterbox|P4a\endcsname{-26.2}
\expandafter\def\csname cvhi@ext1.ext1|paired_diff_calibrated|perth|presence|chatterbox|P4a\endcsname{-4.7}
\expandafter\def\csname cvd@ext1.ext1|paired_diff_calibrated|perth|presence|chatterbox|P4a\endcsname{300}
\expandafter\def\csname cv@ext1.ext1|paired_diff_calibrated|perth|presence|chatterbox|P4a+A\endcsname{-9.7}
\expandafter\def\csname cvlo@ext1.ext1|paired_diff_calibrated|perth|presence|chatterbox|P4a+A\endcsname{-17.5}
\expandafter\def\csname cvhi@ext1.ext1|paired_diff_calibrated|perth|presence|chatterbox|P4a+A\endcsname{-1.7}
\expandafter\def\csname cvd@ext1.ext1|paired_diff_calibrated|perth|presence|chatterbox|P4a+A\endcsname{300}
\expandafter\def\csname cv@ext1.ext1|paired_diff_calibrated|perth|presence|cosyvoice2|C0\endcsname{1.0}
\expandafter\def\csname cvlo@ext1.ext1|paired_diff_calibrated|perth|presence|cosyvoice2|C0\endcsname{0.0}
\expandafter\def\csname cvhi@ext1.ext1|paired_diff_calibrated|perth|presence|cosyvoice2|C0\endcsname{2.7}
\expandafter\def\csname cvd@ext1.ext1|paired_diff_calibrated|perth|presence|cosyvoice2|C0\endcsname{300}
\expandafter\def\csname cv@ext1.ext1|paired_diff_calibrated|perth|presence|cosyvoice2|P1\endcsname{11.7}
\expandafter\def\csname cvlo@ext1.ext1|paired_diff_calibrated|perth|presence|cosyvoice2|P1\endcsname{5.4}
\expandafter\def\csname cvhi@ext1.ext1|paired_diff_calibrated|perth|presence|cosyvoice2|P1\endcsname{17.9}
\expandafter\def\csname cvd@ext1.ext1|paired_diff_calibrated|perth|presence|cosyvoice2|P1\endcsname{300}
\expandafter\def\csname cv@ext1.ext1|paired_diff_calibrated|perth|presence|cosyvoice2|P1+A\endcsname{10.3}
\expandafter\def\csname cvlo@ext1.ext1|paired_diff_calibrated|perth|presence|cosyvoice2|P1+A\endcsname{4.0}
\expandafter\def\csname cvhi@ext1.ext1|paired_diff_calibrated|perth|presence|cosyvoice2|P1+A\endcsname{17.1}
\expandafter\def\csname cvd@ext1.ext1|paired_diff_calibrated|perth|presence|cosyvoice2|P1+A\endcsname{300}
\expandafter\def\csname cv@ext1.ext1|paired_diff_calibrated|perth|presence|cosyvoice2|P2\endcsname{3.3}
\expandafter\def\csname cvlo@ext1.ext1|paired_diff_calibrated|perth|presence|cosyvoice2|P2\endcsname{-1.0}
\expandafter\def\csname cvhi@ext1.ext1|paired_diff_calibrated|perth|presence|cosyvoice2|P2\endcsname{8.4}
\expandafter\def\csname cvd@ext1.ext1|paired_diff_calibrated|perth|presence|cosyvoice2|P2\endcsname{300}
\expandafter\def\csname cv@ext1.ext1|paired_diff_calibrated|perth|presence|cosyvoice2|P2+A\endcsname{4.7}
\expandafter\def\csname cvlo@ext1.ext1|paired_diff_calibrated|perth|presence|cosyvoice2|P2+A\endcsname{-4.4}
\expandafter\def\csname cvhi@ext1.ext1|paired_diff_calibrated|perth|presence|cosyvoice2|P2+A\endcsname{14.4}
\expandafter\def\csname cvd@ext1.ext1|paired_diff_calibrated|perth|presence|cosyvoice2|P2+A\endcsname{300}
\expandafter\def\csname cv@ext1.ext1|paired_diff_calibrated|perth|presence|cosyvoice2|P3\endcsname{-2.3}
\expandafter\def\csname cvlo@ext1.ext1|paired_diff_calibrated|perth|presence|cosyvoice2|P3\endcsname{-11.5}
\expandafter\def\csname cvhi@ext1.ext1|paired_diff_calibrated|perth|presence|cosyvoice2|P3\endcsname{7.4}
\expandafter\def\csname cvd@ext1.ext1|paired_diff_calibrated|perth|presence|cosyvoice2|P3\endcsname{300}
\expandafter\def\csname cv@ext1.ext1|paired_diff_calibrated|perth|presence|cosyvoice2|P3+A\endcsname{-3.0}
\expandafter\def\csname cvlo@ext1.ext1|paired_diff_calibrated|perth|presence|cosyvoice2|P3+A\endcsname{-13.9}
\expandafter\def\csname cvhi@ext1.ext1|paired_diff_calibrated|perth|presence|cosyvoice2|P3+A\endcsname{7.4}
\expandafter\def\csname cvd@ext1.ext1|paired_diff_calibrated|perth|presence|cosyvoice2|P3+A\endcsname{300}
\expandafter\def\csname cv@ext1.ext1|paired_diff_calibrated|perth|presence|cosyvoice2|P4a\endcsname{-26.0}
\expandafter\def\csname cvlo@ext1.ext1|paired_diff_calibrated|perth|presence|cosyvoice2|P4a\endcsname{-35.7}
\expandafter\def\csname cvhi@ext1.ext1|paired_diff_calibrated|perth|presence|cosyvoice2|P4a\endcsname{-16.3}
\expandafter\def\csname cvd@ext1.ext1|paired_diff_calibrated|perth|presence|cosyvoice2|P4a\endcsname{300}
\expandafter\def\csname cv@ext1.ext1|paired_diff_calibrated|perth|presence|cosyvoice2|P4a+A\endcsname{-9.3}
\expandafter\def\csname cvlo@ext1.ext1|paired_diff_calibrated|perth|presence|cosyvoice2|P4a+A\endcsname{-16.9}
\expandafter\def\csname cvhi@ext1.ext1|paired_diff_calibrated|perth|presence|cosyvoice2|P4a+A\endcsname{-1.7}
\expandafter\def\csname cvd@ext1.ext1|paired_diff_calibrated|perth|presence|cosyvoice2|P4a+A\endcsname{300}
\expandafter\def\csname cv@ext1.ext1|paired_diff_calibrated|perth|presence|f5tts|C0\endcsname{1.0}
\expandafter\def\csname cvlo@ext1.ext1|paired_diff_calibrated|perth|presence|f5tts|C0\endcsname{0.0}
\expandafter\def\csname cvhi@ext1.ext1|paired_diff_calibrated|perth|presence|f5tts|C0\endcsname{2.7}
\expandafter\def\csname cvd@ext1.ext1|paired_diff_calibrated|perth|presence|f5tts|C0\endcsname{298}
\expandafter\def\csname cv@ext1.ext1|paired_diff_calibrated|perth|presence|f5tts|P1\endcsname{-18.1}
\expandafter\def\csname cvlo@ext1.ext1|paired_diff_calibrated|perth|presence|f5tts|P1\endcsname{-26.4}
\expandafter\def\csname cvhi@ext1.ext1|paired_diff_calibrated|perth|presence|f5tts|P1\endcsname{-9.4}
\expandafter\def\csname cvd@ext1.ext1|paired_diff_calibrated|perth|presence|f5tts|P1\endcsname{298}
\expandafter\def\csname cv@ext1.ext1|paired_diff_calibrated|perth|presence|f5tts|P1+A\endcsname{-12.4}
\expandafter\def\csname cvlo@ext1.ext1|paired_diff_calibrated|perth|presence|f5tts|P1+A\endcsname{-22.3}
\expandafter\def\csname cvhi@ext1.ext1|paired_diff_calibrated|perth|presence|f5tts|P1+A\endcsname{-2.7}
\expandafter\def\csname cvd@ext1.ext1|paired_diff_calibrated|perth|presence|f5tts|P1+A\endcsname{298}
\expandafter\def\csname cv@ext1.ext1|paired_diff_calibrated|perth|presence|f5tts|P2\endcsname{-36.6}
\expandafter\def\csname cvlo@ext1.ext1|paired_diff_calibrated|perth|presence|f5tts|P2\endcsname{-43.0}
\expandafter\def\csname cvhi@ext1.ext1|paired_diff_calibrated|perth|presence|f5tts|P2\endcsname{-30.0}
\expandafter\def\csname cvd@ext1.ext1|paired_diff_calibrated|perth|presence|f5tts|P2\endcsname{298}
\expandafter\def\csname cv@ext1.ext1|paired_diff_calibrated|perth|presence|f5tts|P2+A\endcsname{-42.3}
\expandafter\def\csname cvlo@ext1.ext1|paired_diff_calibrated|perth|presence|f5tts|P2+A\endcsname{-51.5}
\expandafter\def\csname cvhi@ext1.ext1|paired_diff_calibrated|perth|presence|f5tts|P2+A\endcsname{-32.9}
\expandafter\def\csname cvd@ext1.ext1|paired_diff_calibrated|perth|presence|f5tts|P2+A\endcsname{298}
\expandafter\def\csname cv@ext1.ext1|paired_diff_calibrated|perth|presence|f5tts|P3\endcsname{-7.0}
\expandafter\def\csname cvlo@ext1.ext1|paired_diff_calibrated|perth|presence|f5tts|P3\endcsname{-17.4}
\expandafter\def\csname cvhi@ext1.ext1|paired_diff_calibrated|perth|presence|f5tts|P3\endcsname{3.4}
\expandafter\def\csname cvd@ext1.ext1|paired_diff_calibrated|perth|presence|f5tts|P3\endcsname{298}
\expandafter\def\csname cv@ext1.ext1|paired_diff_calibrated|perth|presence|f5tts|P3+A\endcsname{-9.1}
\expandafter\def\csname cvlo@ext1.ext1|paired_diff_calibrated|perth|presence|f5tts|P3+A\endcsname{-19.7}
\expandafter\def\csname cvhi@ext1.ext1|paired_diff_calibrated|perth|presence|f5tts|P3+A\endcsname{1.4}
\expandafter\def\csname cvd@ext1.ext1|paired_diff_calibrated|perth|presence|f5tts|P3+A\endcsname{298}
\expandafter\def\csname cv@ext1.ext1|paired_diff_calibrated|perth|presence|f5tts|P4a\endcsname{-13.4}
\expandafter\def\csname cvlo@ext1.ext1|paired_diff_calibrated|perth|presence|f5tts|P4a\endcsname{-25.2}
\expandafter\def\csname cvhi@ext1.ext1|paired_diff_calibrated|perth|presence|f5tts|P4a\endcsname{-2.0}
\expandafter\def\csname cvd@ext1.ext1|paired_diff_calibrated|perth|presence|f5tts|P4a\endcsname{298}
\expandafter\def\csname cv@ext1.ext1|paired_diff_calibrated|perth|presence|f5tts|P4a+A\endcsname{-3.4}
\expandafter\def\csname cvlo@ext1.ext1|paired_diff_calibrated|perth|presence|f5tts|P4a+A\endcsname{-12.7}
\expandafter\def\csname cvhi@ext1.ext1|paired_diff_calibrated|perth|presence|f5tts|P4a+A\endcsname{5.7}
\expandafter\def\csname cvd@ext1.ext1|paired_diff_calibrated|perth|presence|f5tts|P4a+A\endcsname{298}
\expandafter\def\csname cv@ext1.ext1|paired_diff_calibrated|timbre|payload10|chatterbox|C0\endcsname{0.0}
\expandafter\def\csname cvlo@ext1.ext1|paired_diff_calibrated|timbre|payload10|chatterbox|C0\endcsname{0.0}
\expandafter\def\csname cvhi@ext1.ext1|paired_diff_calibrated|timbre|payload10|chatterbox|C0\endcsname{0.0}
\expandafter\def\csname cvd@ext1.ext1|paired_diff_calibrated|timbre|payload10|chatterbox|C0\endcsname{300}
\expandafter\def\csname cv@ext1.ext1|paired_diff_calibrated|timbre|payload10|chatterbox|P1\endcsname{1.3}
\expandafter\def\csname cvlo@ext1.ext1|paired_diff_calibrated|timbre|payload10|chatterbox|P1\endcsname{0.0}
\expandafter\def\csname cvhi@ext1.ext1|paired_diff_calibrated|timbre|payload10|chatterbox|P1\endcsname{3.0}
\expandafter\def\csname cvd@ext1.ext1|paired_diff_calibrated|timbre|payload10|chatterbox|P1\endcsname{300}
\expandafter\def\csname cv@ext1.ext1|paired_diff_calibrated|timbre|payload10|chatterbox|P1+A\endcsname{1.0}
\expandafter\def\csname cvlo@ext1.ext1|paired_diff_calibrated|timbre|payload10|chatterbox|P1+A\endcsname{-2.3}
\expandafter\def\csname cvhi@ext1.ext1|paired_diff_calibrated|timbre|payload10|chatterbox|P1+A\endcsname{4.3}
\expandafter\def\csname cvd@ext1.ext1|paired_diff_calibrated|timbre|payload10|chatterbox|P1+A\endcsname{300}
\expandafter\def\csname cv@ext1.ext1|paired_diff_calibrated|timbre|payload10|chatterbox|P2\endcsname{0.0}
\expandafter\def\csname cvlo@ext1.ext1|paired_diff_calibrated|timbre|payload10|chatterbox|P2\endcsname{0.0}
\expandafter\def\csname cvhi@ext1.ext1|paired_diff_calibrated|timbre|payload10|chatterbox|P2\endcsname{0.0}
\expandafter\def\csname cvd@ext1.ext1|paired_diff_calibrated|timbre|payload10|chatterbox|P2\endcsname{300}
\expandafter\def\csname cv@ext1.ext1|paired_diff_calibrated|timbre|payload10|chatterbox|P2+A\endcsname{-1.7}
\expandafter\def\csname cvlo@ext1.ext1|paired_diff_calibrated|timbre|payload10|chatterbox|P2+A\endcsname{-7.7}
\expandafter\def\csname cvhi@ext1.ext1|paired_diff_calibrated|timbre|payload10|chatterbox|P2+A\endcsname{4.3}
\expandafter\def\csname cvd@ext1.ext1|paired_diff_calibrated|timbre|payload10|chatterbox|P2+A\endcsname{300}
\expandafter\def\csname cv@ext1.ext1|paired_diff_calibrated|timbre|payload10|chatterbox|P3\endcsname{-2.3}
\expandafter\def\csname cvlo@ext1.ext1|paired_diff_calibrated|timbre|payload10|chatterbox|P3\endcsname{-7.6}
\expandafter\def\csname cvhi@ext1.ext1|paired_diff_calibrated|timbre|payload10|chatterbox|P3\endcsname{3.2}
\expandafter\def\csname cvd@ext1.ext1|paired_diff_calibrated|timbre|payload10|chatterbox|P3\endcsname{300}
\expandafter\def\csname cv@ext1.ext1|paired_diff_calibrated|timbre|payload10|chatterbox|P3+A\endcsname{-8.0}
\expandafter\def\csname cvlo@ext1.ext1|paired_diff_calibrated|timbre|payload10|chatterbox|P3+A\endcsname{-13.3}
\expandafter\def\csname cvhi@ext1.ext1|paired_diff_calibrated|timbre|payload10|chatterbox|P3+A\endcsname{-2.9}
\expandafter\def\csname cvd@ext1.ext1|paired_diff_calibrated|timbre|payload10|chatterbox|P3+A\endcsname{300}
\expandafter\def\csname cv@ext1.ext1|paired_diff_calibrated|timbre|payload10|chatterbox|P4a\endcsname{-1.7}
\expandafter\def\csname cvlo@ext1.ext1|paired_diff_calibrated|timbre|payload10|chatterbox|P4a\endcsname{-5.3}
\expandafter\def\csname cvhi@ext1.ext1|paired_diff_calibrated|timbre|payload10|chatterbox|P4a\endcsname{1.7}
\expandafter\def\csname cvd@ext1.ext1|paired_diff_calibrated|timbre|payload10|chatterbox|P4a\endcsname{300}
\expandafter\def\csname cv@ext1.ext1|paired_diff_calibrated|timbre|payload10|chatterbox|P4a+A\endcsname{-5.0}
\expandafter\def\csname cvlo@ext1.ext1|paired_diff_calibrated|timbre|payload10|chatterbox|P4a+A\endcsname{-7.9}
\expandafter\def\csname cvhi@ext1.ext1|paired_diff_calibrated|timbre|payload10|chatterbox|P4a+A\endcsname{-2.7}
\expandafter\def\csname cvd@ext1.ext1|paired_diff_calibrated|timbre|payload10|chatterbox|P4a+A\endcsname{300}
\expandafter\def\csname cv@ext1.ext1|paired_diff_calibrated|timbre|payload10|cosyvoice2|C0\endcsname{0.0}
\expandafter\def\csname cvlo@ext1.ext1|paired_diff_calibrated|timbre|payload10|cosyvoice2|C0\endcsname{0.0}
\expandafter\def\csname cvhi@ext1.ext1|paired_diff_calibrated|timbre|payload10|cosyvoice2|C0\endcsname{0.0}
\expandafter\def\csname cvd@ext1.ext1|paired_diff_calibrated|timbre|payload10|cosyvoice2|C0\endcsname{300}
\expandafter\def\csname cv@ext1.ext1|paired_diff_calibrated|timbre|payload10|cosyvoice2|P1\endcsname{-0.3}
\expandafter\def\csname cvlo@ext1.ext1|paired_diff_calibrated|timbre|payload10|cosyvoice2|P1\endcsname{-2.6}
\expandafter\def\csname cvhi@ext1.ext1|paired_diff_calibrated|timbre|payload10|cosyvoice2|P1\endcsname{1.7}
\expandafter\def\csname cvd@ext1.ext1|paired_diff_calibrated|timbre|payload10|cosyvoice2|P1\endcsname{300}
\expandafter\def\csname cv@ext1.ext1|paired_diff_calibrated|timbre|payload10|cosyvoice2|P1+A\endcsname{2.0}
\expandafter\def\csname cvlo@ext1.ext1|paired_diff_calibrated|timbre|payload10|cosyvoice2|P1+A\endcsname{-1.0}
\expandafter\def\csname cvhi@ext1.ext1|paired_diff_calibrated|timbre|payload10|cosyvoice2|P1+A\endcsname{5.0}
\expandafter\def\csname cvd@ext1.ext1|paired_diff_calibrated|timbre|payload10|cosyvoice2|P1+A\endcsname{300}
\expandafter\def\csname cv@ext1.ext1|paired_diff_calibrated|timbre|payload10|cosyvoice2|P2\endcsname{0.0}
\expandafter\def\csname cvlo@ext1.ext1|paired_diff_calibrated|timbre|payload10|cosyvoice2|P2\endcsname{0.0}
\expandafter\def\csname cvhi@ext1.ext1|paired_diff_calibrated|timbre|payload10|cosyvoice2|P2\endcsname{0.0}
\expandafter\def\csname cvd@ext1.ext1|paired_diff_calibrated|timbre|payload10|cosyvoice2|P2\endcsname{300}
\expandafter\def\csname cv@ext1.ext1|paired_diff_calibrated|timbre|payload10|cosyvoice2|P2+A\endcsname{4.3}
\expandafter\def\csname cvlo@ext1.ext1|paired_diff_calibrated|timbre|payload10|cosyvoice2|P2+A\endcsname{-1.4}
\expandafter\def\csname cvhi@ext1.ext1|paired_diff_calibrated|timbre|payload10|cosyvoice2|P2+A\endcsname{10.0}
\expandafter\def\csname cvd@ext1.ext1|paired_diff_calibrated|timbre|payload10|cosyvoice2|P2+A\endcsname{300}
\expandafter\def\csname cv@ext1.ext1|paired_diff_calibrated|timbre|payload10|cosyvoice2|P3\endcsname{2.0}
\expandafter\def\csname cvlo@ext1.ext1|paired_diff_calibrated|timbre|payload10|cosyvoice2|P3\endcsname{-3.7}
\expandafter\def\csname cvhi@ext1.ext1|paired_diff_calibrated|timbre|payload10|cosyvoice2|P3\endcsname{7.9}
\expandafter\def\csname cvd@ext1.ext1|paired_diff_calibrated|timbre|payload10|cosyvoice2|P3\endcsname{300}
\expandafter\def\csname cv@ext1.ext1|paired_diff_calibrated|timbre|payload10|cosyvoice2|P3+A\endcsname{-5.7}
\expandafter\def\csname cvlo@ext1.ext1|paired_diff_calibrated|timbre|payload10|cosyvoice2|P3+A\endcsname{-10.7}
\expandafter\def\csname cvhi@ext1.ext1|paired_diff_calibrated|timbre|payload10|cosyvoice2|P3+A\endcsname{-0.3}
\expandafter\def\csname cvd@ext1.ext1|paired_diff_calibrated|timbre|payload10|cosyvoice2|P3+A\endcsname{300}
\expandafter\def\csname cv@ext1.ext1|paired_diff_calibrated|timbre|payload10|cosyvoice2|P4a\endcsname{-1.7}
\expandafter\def\csname cvlo@ext1.ext1|paired_diff_calibrated|timbre|payload10|cosyvoice2|P4a\endcsname{-5.3}
\expandafter\def\csname cvhi@ext1.ext1|paired_diff_calibrated|timbre|payload10|cosyvoice2|P4a\endcsname{2.0}
\expandafter\def\csname cvd@ext1.ext1|paired_diff_calibrated|timbre|payload10|cosyvoice2|P4a\endcsname{300}
\expandafter\def\csname cv@ext1.ext1|paired_diff_calibrated|timbre|payload10|cosyvoice2|P4a+A\endcsname{-3.7}
\expandafter\def\csname cvlo@ext1.ext1|paired_diff_calibrated|timbre|payload10|cosyvoice2|P4a+A\endcsname{-6.7}
\expandafter\def\csname cvhi@ext1.ext1|paired_diff_calibrated|timbre|payload10|cosyvoice2|P4a+A\endcsname{-0.7}
\expandafter\def\csname cvd@ext1.ext1|paired_diff_calibrated|timbre|payload10|cosyvoice2|P4a+A\endcsname{300}
\expandafter\def\csname cv@ext1.ext1|paired_diff_calibrated|timbre|payload10|f5tts|C0\endcsname{0.0}
\expandafter\def\csname cvlo@ext1.ext1|paired_diff_calibrated|timbre|payload10|f5tts|C0\endcsname{0.0}
\expandafter\def\csname cvhi@ext1.ext1|paired_diff_calibrated|timbre|payload10|f5tts|C0\endcsname{0.0}
\expandafter\def\csname cvd@ext1.ext1|paired_diff_calibrated|timbre|payload10|f5tts|C0\endcsname{298}
\expandafter\def\csname cv@ext1.ext1|paired_diff_calibrated|timbre|payload10|f5tts|P1\endcsname{-0.7}
\expandafter\def\csname cvlo@ext1.ext1|paired_diff_calibrated|timbre|payload10|f5tts|P1\endcsname{-2.4}
\expandafter\def\csname cvhi@ext1.ext1|paired_diff_calibrated|timbre|payload10|f5tts|P1\endcsname{1.0}
\expandafter\def\csname cvd@ext1.ext1|paired_diff_calibrated|timbre|payload10|f5tts|P1\endcsname{298}
\expandafter\def\csname cv@ext1.ext1|paired_diff_calibrated|timbre|payload10|f5tts|P1+A\endcsname{-1.0}
\expandafter\def\csname cvlo@ext1.ext1|paired_diff_calibrated|timbre|payload10|f5tts|P1+A\endcsname{-4.8}
\expandafter\def\csname cvhi@ext1.ext1|paired_diff_calibrated|timbre|payload10|f5tts|P1+A\endcsname{3.0}
\expandafter\def\csname cvd@ext1.ext1|paired_diff_calibrated|timbre|payload10|f5tts|P1+A\endcsname{298}
\expandafter\def\csname cv@ext1.ext1|paired_diff_calibrated|timbre|payload10|f5tts|P2\endcsname{0.0}
\expandafter\def\csname cvlo@ext1.ext1|paired_diff_calibrated|timbre|payload10|f5tts|P2\endcsname{0.0}
\expandafter\def\csname cvhi@ext1.ext1|paired_diff_calibrated|timbre|payload10|f5tts|P2\endcsname{0.0}
\expandafter\def\csname cvd@ext1.ext1|paired_diff_calibrated|timbre|payload10|f5tts|P2\endcsname{298}
\expandafter\def\csname cv@ext1.ext1|paired_diff_calibrated|timbre|payload10|f5tts|P2+A\endcsname{-9.1}
\expandafter\def\csname cvlo@ext1.ext1|paired_diff_calibrated|timbre|payload10|f5tts|P2+A\endcsname{-15.4}
\expandafter\def\csname cvhi@ext1.ext1|paired_diff_calibrated|timbre|payload10|f5tts|P2+A\endcsname{-2.7}
\expandafter\def\csname cvd@ext1.ext1|paired_diff_calibrated|timbre|payload10|f5tts|P2+A\endcsname{298}
\expandafter\def\csname cv@ext1.ext1|paired_diff_calibrated|timbre|payload10|f5tts|P3\endcsname{-5.7}
\expandafter\def\csname cvlo@ext1.ext1|paired_diff_calibrated|timbre|payload10|f5tts|P3\endcsname{-11.7}
\expandafter\def\csname cvhi@ext1.ext1|paired_diff_calibrated|timbre|payload10|f5tts|P3\endcsname{0.0}
\expandafter\def\csname cvd@ext1.ext1|paired_diff_calibrated|timbre|payload10|f5tts|P3\endcsname{298}
\expandafter\def\csname cv@ext1.ext1|paired_diff_calibrated|timbre|payload10|f5tts|P3+A\endcsname{-10.1}
\expandafter\def\csname cvlo@ext1.ext1|paired_diff_calibrated|timbre|payload10|f5tts|P3+A\endcsname{-15.7}
\expandafter\def\csname cvhi@ext1.ext1|paired_diff_calibrated|timbre|payload10|f5tts|P3+A\endcsname{-4.4}
\expandafter\def\csname cvd@ext1.ext1|paired_diff_calibrated|timbre|payload10|f5tts|P3+A\endcsname{298}
\expandafter\def\csname cv@ext1.ext1|paired_diff_calibrated|timbre|payload10|f5tts|P4a\endcsname{-2.4}
\expandafter\def\csname cvlo@ext1.ext1|paired_diff_calibrated|timbre|payload10|f5tts|P4a\endcsname{-6.7}
\expandafter\def\csname cvhi@ext1.ext1|paired_diff_calibrated|timbre|payload10|f5tts|P4a\endcsname{1.7}
\expandafter\def\csname cvd@ext1.ext1|paired_diff_calibrated|timbre|payload10|f5tts|P4a\endcsname{298}
\expandafter\def\csname cv@ext1.ext1|paired_diff_calibrated|timbre|payload10|f5tts|P4a+A\endcsname{-3.4}
\expandafter\def\csname cvlo@ext1.ext1|paired_diff_calibrated|timbre|payload10|f5tts|P4a+A\endcsname{-7.0}
\expandafter\def\csname cvhi@ext1.ext1|paired_diff_calibrated|timbre|payload10|f5tts|P4a+A\endcsname{0.0}
\expandafter\def\csname cvd@ext1.ext1|paired_diff_calibrated|timbre|payload10|f5tts|P4a+A\endcsname{298}
\expandafter\def\csname cv@ext1.ext1|paired_diff_default|audioseal_base_a0.5|chatterbox|C0\endcsname{0.0}
\expandafter\def\csname cvlo@ext1.ext1|paired_diff_default|audioseal_base_a0.5|chatterbox|C0\endcsname{0.0}
\expandafter\def\csname cvhi@ext1.ext1|paired_diff_default|audioseal_base_a0.5|chatterbox|C0\endcsname{0.0}
\expandafter\def\csname cvd@ext1.ext1|paired_diff_default|audioseal_base_a0.5|chatterbox|C0\endcsname{300}
\expandafter\def\csname cv@ext1.ext1|paired_diff_default|audioseal_base_a0.5|chatterbox|P1\endcsname{0.0}
\expandafter\def\csname cvlo@ext1.ext1|paired_diff_default|audioseal_base_a0.5|chatterbox|P1\endcsname{0.0}
\expandafter\def\csname cvhi@ext1.ext1|paired_diff_default|audioseal_base_a0.5|chatterbox|P1\endcsname{0.0}
\expandafter\def\csname cvd@ext1.ext1|paired_diff_default|audioseal_base_a0.5|chatterbox|P1\endcsname{300}
\expandafter\def\csname cv@ext1.ext1|paired_diff_default|audioseal_base_a0.5|chatterbox|P1+A\endcsname{0.0}
\expandafter\def\csname cvlo@ext1.ext1|paired_diff_default|audioseal_base_a0.5|chatterbox|P1+A\endcsname{0.0}
\expandafter\def\csname cvhi@ext1.ext1|paired_diff_default|audioseal_base_a0.5|chatterbox|P1+A\endcsname{0.0}
\expandafter\def\csname cvd@ext1.ext1|paired_diff_default|audioseal_base_a0.5|chatterbox|P1+A\endcsname{300}
\expandafter\def\csname cv@ext1.ext1|paired_diff_default|audioseal_base_a0.5|chatterbox|P2\endcsname{0.7}
\expandafter\def\csname cvlo@ext1.ext1|paired_diff_default|audioseal_base_a0.5|chatterbox|P2\endcsname{0.0}
\expandafter\def\csname cvhi@ext1.ext1|paired_diff_default|audioseal_base_a0.5|chatterbox|P2\endcsname{1.7}
\expandafter\def\csname cvd@ext1.ext1|paired_diff_default|audioseal_base_a0.5|chatterbox|P2\endcsname{300}
\expandafter\def\csname cv@ext1.ext1|paired_diff_default|audioseal_base_a0.5|chatterbox|P2+A\endcsname{0.0}
\expandafter\def\csname cvlo@ext1.ext1|paired_diff_default|audioseal_base_a0.5|chatterbox|P2+A\endcsname{0.0}
\expandafter\def\csname cvhi@ext1.ext1|paired_diff_default|audioseal_base_a0.5|chatterbox|P2+A\endcsname{0.0}
\expandafter\def\csname cvd@ext1.ext1|paired_diff_default|audioseal_base_a0.5|chatterbox|P2+A\endcsname{300}
\expandafter\def\csname cv@ext1.ext1|paired_diff_default|audioseal_base_a0.5|chatterbox|P3\endcsname{0.0}
\expandafter\def\csname cvlo@ext1.ext1|paired_diff_default|audioseal_base_a0.5|chatterbox|P3\endcsname{0.0}
\expandafter\def\csname cvhi@ext1.ext1|paired_diff_default|audioseal_base_a0.5|chatterbox|P3\endcsname{0.0}
\expandafter\def\csname cvd@ext1.ext1|paired_diff_default|audioseal_base_a0.5|chatterbox|P3\endcsname{300}
\expandafter\def\csname cv@ext1.ext1|paired_diff_default|audioseal_base_a0.5|chatterbox|P3+A\endcsname{0.0}
\expandafter\def\csname cvlo@ext1.ext1|paired_diff_default|audioseal_base_a0.5|chatterbox|P3+A\endcsname{0.0}
\expandafter\def\csname cvhi@ext1.ext1|paired_diff_default|audioseal_base_a0.5|chatterbox|P3+A\endcsname{0.0}
\expandafter\def\csname cvd@ext1.ext1|paired_diff_default|audioseal_base_a0.5|chatterbox|P3+A\endcsname{300}
\expandafter\def\csname cv@ext1.ext1|paired_diff_default|audioseal_base_a0.5|chatterbox|P4a\endcsname{0.0}
\expandafter\def\csname cvlo@ext1.ext1|paired_diff_default|audioseal_base_a0.5|chatterbox|P4a\endcsname{0.0}
\expandafter\def\csname cvhi@ext1.ext1|paired_diff_default|audioseal_base_a0.5|chatterbox|P4a\endcsname{0.0}
\expandafter\def\csname cvd@ext1.ext1|paired_diff_default|audioseal_base_a0.5|chatterbox|P4a\endcsname{300}
\expandafter\def\csname cv@ext1.ext1|paired_diff_default|audioseal_base_a0.5|chatterbox|P4a+A\endcsname{0.0}
\expandafter\def\csname cvlo@ext1.ext1|paired_diff_default|audioseal_base_a0.5|chatterbox|P4a+A\endcsname{0.0}
\expandafter\def\csname cvhi@ext1.ext1|paired_diff_default|audioseal_base_a0.5|chatterbox|P4a+A\endcsname{0.0}
\expandafter\def\csname cvd@ext1.ext1|paired_diff_default|audioseal_base_a0.5|chatterbox|P4a+A\endcsname{300}
\expandafter\def\csname cv@ext1.ext1|paired_diff_default|audioseal_base_a0.5|chatterbox|clean\endcsname{0.0}
\expandafter\def\csname cvlo@ext1.ext1|paired_diff_default|audioseal_base_a0.5|chatterbox|clean\endcsname{0.0}
\expandafter\def\csname cvhi@ext1.ext1|paired_diff_default|audioseal_base_a0.5|chatterbox|clean\endcsname{0.0}
\expandafter\def\csname cvd@ext1.ext1|paired_diff_default|audioseal_base_a0.5|chatterbox|clean\endcsname{300}
\expandafter\def\csname cv@ext1.ext1|paired_diff_default|audioseal_base_a0.5|cosyvoice2|C0\endcsname{0.0}
\expandafter\def\csname cvlo@ext1.ext1|paired_diff_default|audioseal_base_a0.5|cosyvoice2|C0\endcsname{0.0}
\expandafter\def\csname cvhi@ext1.ext1|paired_diff_default|audioseal_base_a0.5|cosyvoice2|C0\endcsname{0.0}
\expandafter\def\csname cvd@ext1.ext1|paired_diff_default|audioseal_base_a0.5|cosyvoice2|C0\endcsname{300}
\expandafter\def\csname cv@ext1.ext1|paired_diff_default|audioseal_base_a0.5|cosyvoice2|P1\endcsname{0.0}
\expandafter\def\csname cvlo@ext1.ext1|paired_diff_default|audioseal_base_a0.5|cosyvoice2|P1\endcsname{0.0}
\expandafter\def\csname cvhi@ext1.ext1|paired_diff_default|audioseal_base_a0.5|cosyvoice2|P1\endcsname{0.0}
\expandafter\def\csname cvd@ext1.ext1|paired_diff_default|audioseal_base_a0.5|cosyvoice2|P1\endcsname{300}
\expandafter\def\csname cv@ext1.ext1|paired_diff_default|audioseal_base_a0.5|cosyvoice2|P1+A\endcsname{0.0}
\expandafter\def\csname cvlo@ext1.ext1|paired_diff_default|audioseal_base_a0.5|cosyvoice2|P1+A\endcsname{0.0}
\expandafter\def\csname cvhi@ext1.ext1|paired_diff_default|audioseal_base_a0.5|cosyvoice2|P1+A\endcsname{0.0}
\expandafter\def\csname cvd@ext1.ext1|paired_diff_default|audioseal_base_a0.5|cosyvoice2|P1+A\endcsname{300}
\expandafter\def\csname cv@ext1.ext1|paired_diff_default|audioseal_base_a0.5|cosyvoice2|P2\endcsname{0.0}
\expandafter\def\csname cvlo@ext1.ext1|paired_diff_default|audioseal_base_a0.5|cosyvoice2|P2\endcsname{0.0}
\expandafter\def\csname cvhi@ext1.ext1|paired_diff_default|audioseal_base_a0.5|cosyvoice2|P2\endcsname{0.0}
\expandafter\def\csname cvd@ext1.ext1|paired_diff_default|audioseal_base_a0.5|cosyvoice2|P2\endcsname{300}
\expandafter\def\csname cv@ext1.ext1|paired_diff_default|audioseal_base_a0.5|cosyvoice2|P2+A\endcsname{0.0}
\expandafter\def\csname cvlo@ext1.ext1|paired_diff_default|audioseal_base_a0.5|cosyvoice2|P2+A\endcsname{0.0}
\expandafter\def\csname cvhi@ext1.ext1|paired_diff_default|audioseal_base_a0.5|cosyvoice2|P2+A\endcsname{0.0}
\expandafter\def\csname cvd@ext1.ext1|paired_diff_default|audioseal_base_a0.5|cosyvoice2|P2+A\endcsname{300}
\expandafter\def\csname cv@ext1.ext1|paired_diff_default|audioseal_base_a0.5|cosyvoice2|P3\endcsname{0.0}
\expandafter\def\csname cvlo@ext1.ext1|paired_diff_default|audioseal_base_a0.5|cosyvoice2|P3\endcsname{0.0}
\expandafter\def\csname cvhi@ext1.ext1|paired_diff_default|audioseal_base_a0.5|cosyvoice2|P3\endcsname{0.0}
\expandafter\def\csname cvd@ext1.ext1|paired_diff_default|audioseal_base_a0.5|cosyvoice2|P3\endcsname{300}
\expandafter\def\csname cv@ext1.ext1|paired_diff_default|audioseal_base_a0.5|cosyvoice2|P3+A\endcsname{0.0}
\expandafter\def\csname cvlo@ext1.ext1|paired_diff_default|audioseal_base_a0.5|cosyvoice2|P3+A\endcsname{0.0}
\expandafter\def\csname cvhi@ext1.ext1|paired_diff_default|audioseal_base_a0.5|cosyvoice2|P3+A\endcsname{0.0}
\expandafter\def\csname cvd@ext1.ext1|paired_diff_default|audioseal_base_a0.5|cosyvoice2|P3+A\endcsname{300}
\expandafter\def\csname cv@ext1.ext1|paired_diff_default|audioseal_base_a0.5|cosyvoice2|P4a\endcsname{0.0}
\expandafter\def\csname cvlo@ext1.ext1|paired_diff_default|audioseal_base_a0.5|cosyvoice2|P4a\endcsname{0.0}
\expandafter\def\csname cvhi@ext1.ext1|paired_diff_default|audioseal_base_a0.5|cosyvoice2|P4a\endcsname{0.0}
\expandafter\def\csname cvd@ext1.ext1|paired_diff_default|audioseal_base_a0.5|cosyvoice2|P4a\endcsname{300}
\expandafter\def\csname cv@ext1.ext1|paired_diff_default|audioseal_base_a0.5|cosyvoice2|P4a+A\endcsname{0.0}
\expandafter\def\csname cvlo@ext1.ext1|paired_diff_default|audioseal_base_a0.5|cosyvoice2|P4a+A\endcsname{0.0}
\expandafter\def\csname cvhi@ext1.ext1|paired_diff_default|audioseal_base_a0.5|cosyvoice2|P4a+A\endcsname{0.0}
\expandafter\def\csname cvd@ext1.ext1|paired_diff_default|audioseal_base_a0.5|cosyvoice2|P4a+A\endcsname{300}
\expandafter\def\csname cv@ext1.ext1|paired_diff_default|audioseal_base_a0.5|cosyvoice2|clean\endcsname{0.0}
\expandafter\def\csname cvlo@ext1.ext1|paired_diff_default|audioseal_base_a0.5|cosyvoice2|clean\endcsname{0.0}
\expandafter\def\csname cvhi@ext1.ext1|paired_diff_default|audioseal_base_a0.5|cosyvoice2|clean\endcsname{0.0}
\expandafter\def\csname cvd@ext1.ext1|paired_diff_default|audioseal_base_a0.5|cosyvoice2|clean\endcsname{300}
\expandafter\def\csname cv@ext1.ext1|paired_diff_default|audioseal_base_a0.5|f5tts|C0\endcsname{0.0}
\expandafter\def\csname cvlo@ext1.ext1|paired_diff_default|audioseal_base_a0.5|f5tts|C0\endcsname{0.0}
\expandafter\def\csname cvhi@ext1.ext1|paired_diff_default|audioseal_base_a0.5|f5tts|C0\endcsname{0.0}
\expandafter\def\csname cvd@ext1.ext1|paired_diff_default|audioseal_base_a0.5|f5tts|C0\endcsname{298}
\expandafter\def\csname cv@ext1.ext1|paired_diff_default|audioseal_base_a0.5|f5tts|P1\endcsname{0.3}
\expandafter\def\csname cvlo@ext1.ext1|paired_diff_default|audioseal_base_a0.5|f5tts|P1\endcsname{0.0}
\expandafter\def\csname cvhi@ext1.ext1|paired_diff_default|audioseal_base_a0.5|f5tts|P1\endcsname{1.0}
\expandafter\def\csname cvd@ext1.ext1|paired_diff_default|audioseal_base_a0.5|f5tts|P1\endcsname{298}
\expandafter\def\csname cv@ext1.ext1|paired_diff_default|audioseal_base_a0.5|f5tts|P1+A\endcsname{0.0}
\expandafter\def\csname cvlo@ext1.ext1|paired_diff_default|audioseal_base_a0.5|f5tts|P1+A\endcsname{0.0}
\expandafter\def\csname cvhi@ext1.ext1|paired_diff_default|audioseal_base_a0.5|f5tts|P1+A\endcsname{0.0}
\expandafter\def\csname cvd@ext1.ext1|paired_diff_default|audioseal_base_a0.5|f5tts|P1+A\endcsname{298}
\expandafter\def\csname cv@ext1.ext1|paired_diff_default|audioseal_base_a0.5|f5tts|P2\endcsname{1.0}
\expandafter\def\csname cvlo@ext1.ext1|paired_diff_default|audioseal_base_a0.5|f5tts|P2\endcsname{0.0}
\expandafter\def\csname cvhi@ext1.ext1|paired_diff_default|audioseal_base_a0.5|f5tts|P2\endcsname{2.3}
\expandafter\def\csname cvd@ext1.ext1|paired_diff_default|audioseal_base_a0.5|f5tts|P2\endcsname{298}
\expandafter\def\csname cv@ext1.ext1|paired_diff_default|audioseal_base_a0.5|f5tts|P2+A\endcsname{0.0}
\expandafter\def\csname cvlo@ext1.ext1|paired_diff_default|audioseal_base_a0.5|f5tts|P2+A\endcsname{0.0}
\expandafter\def\csname cvhi@ext1.ext1|paired_diff_default|audioseal_base_a0.5|f5tts|P2+A\endcsname{0.0}
\expandafter\def\csname cvd@ext1.ext1|paired_diff_default|audioseal_base_a0.5|f5tts|P2+A\endcsname{298}
\expandafter\def\csname cv@ext1.ext1|paired_diff_default|audioseal_base_a0.5|f5tts|P3\endcsname{0.0}
\expandafter\def\csname cvlo@ext1.ext1|paired_diff_default|audioseal_base_a0.5|f5tts|P3\endcsname{0.0}
\expandafter\def\csname cvhi@ext1.ext1|paired_diff_default|audioseal_base_a0.5|f5tts|P3\endcsname{0.0}
\expandafter\def\csname cvd@ext1.ext1|paired_diff_default|audioseal_base_a0.5|f5tts|P3\endcsname{298}
\expandafter\def\csname cv@ext1.ext1|paired_diff_default|audioseal_base_a0.5|f5tts|P3+A\endcsname{0.0}
\expandafter\def\csname cvlo@ext1.ext1|paired_diff_default|audioseal_base_a0.5|f5tts|P3+A\endcsname{0.0}
\expandafter\def\csname cvhi@ext1.ext1|paired_diff_default|audioseal_base_a0.5|f5tts|P3+A\endcsname{0.0}
\expandafter\def\csname cvd@ext1.ext1|paired_diff_default|audioseal_base_a0.5|f5tts|P3+A\endcsname{298}
\expandafter\def\csname cv@ext1.ext1|paired_diff_default|audioseal_base_a0.5|f5tts|P4a\endcsname{0.0}
\expandafter\def\csname cvlo@ext1.ext1|paired_diff_default|audioseal_base_a0.5|f5tts|P4a\endcsname{0.0}
\expandafter\def\csname cvhi@ext1.ext1|paired_diff_default|audioseal_base_a0.5|f5tts|P4a\endcsname{0.0}
\expandafter\def\csname cvd@ext1.ext1|paired_diff_default|audioseal_base_a0.5|f5tts|P4a\endcsname{298}
\expandafter\def\csname cv@ext1.ext1|paired_diff_default|audioseal_base_a0.5|f5tts|P4a+A\endcsname{0.0}
\expandafter\def\csname cvlo@ext1.ext1|paired_diff_default|audioseal_base_a0.5|f5tts|P4a+A\endcsname{0.0}
\expandafter\def\csname cvhi@ext1.ext1|paired_diff_default|audioseal_base_a0.5|f5tts|P4a+A\endcsname{0.0}
\expandafter\def\csname cvd@ext1.ext1|paired_diff_default|audioseal_base_a0.5|f5tts|P4a+A\endcsname{298}
\expandafter\def\csname cv@ext1.ext1|paired_diff_default|audioseal_base_a0.5|f5tts|clean\endcsname{0.0}
\expandafter\def\csname cvlo@ext1.ext1|paired_diff_default|audioseal_base_a0.5|f5tts|clean\endcsname{0.0}
\expandafter\def\csname cvhi@ext1.ext1|paired_diff_default|audioseal_base_a0.5|f5tts|clean\endcsname{0.0}
\expandafter\def\csname cvd@ext1.ext1|paired_diff_default|audioseal_base_a0.5|f5tts|clean\endcsname{298}
\expandafter\def\csname cv@ext1.ext1|paired_diff_default|audioseal_base|chatterbox|C0\endcsname{0.0}
\expandafter\def\csname cvlo@ext1.ext1|paired_diff_default|audioseal_base|chatterbox|C0\endcsname{0.0}
\expandafter\def\csname cvhi@ext1.ext1|paired_diff_default|audioseal_base|chatterbox|C0\endcsname{0.0}
\expandafter\def\csname cvd@ext1.ext1|paired_diff_default|audioseal_base|chatterbox|C0\endcsname{300}
\expandafter\def\csname cv@ext1.ext1|paired_diff_default|audioseal_base|chatterbox|C1b\endcsname{0.0}
\expandafter\def\csname cvlo@ext1.ext1|paired_diff_default|audioseal_base|chatterbox|C1b\endcsname{0.0}
\expandafter\def\csname cvhi@ext1.ext1|paired_diff_default|audioseal_base|chatterbox|C1b\endcsname{0.0}
\expandafter\def\csname cvd@ext1.ext1|paired_diff_default|audioseal_base|chatterbox|C1b\endcsname{300}
\expandafter\def\csname cv@ext1.ext1|paired_diff_default|audioseal_base|chatterbox|P1\endcsname{-0.7}
\expandafter\def\csname cvlo@ext1.ext1|paired_diff_default|audioseal_base|chatterbox|P1\endcsname{-3.1}
\expandafter\def\csname cvhi@ext1.ext1|paired_diff_default|audioseal_base|chatterbox|P1\endcsname{2.0}
\expandafter\def\csname cvd@ext1.ext1|paired_diff_default|audioseal_base|chatterbox|P1\endcsname{300}
\expandafter\def\csname cv@ext1.ext1|paired_diff_default|audioseal_base|chatterbox|P1+A\endcsname{-0.3}
\expandafter\def\csname cvlo@ext1.ext1|paired_diff_default|audioseal_base|chatterbox|P1+A\endcsname{-1.0}
\expandafter\def\csname cvhi@ext1.ext1|paired_diff_default|audioseal_base|chatterbox|P1+A\endcsname{0.0}
\expandafter\def\csname cvd@ext1.ext1|paired_diff_default|audioseal_base|chatterbox|P1+A\endcsname{300}
\expandafter\def\csname cv@ext1.ext1|paired_diff_default|audioseal_base|chatterbox|P2\endcsname{-28.7}
\expandafter\def\csname cvlo@ext1.ext1|paired_diff_default|audioseal_base|chatterbox|P2\endcsname{-37.0}
\expandafter\def\csname cvhi@ext1.ext1|paired_diff_default|audioseal_base|chatterbox|P2\endcsname{-20.7}
\expandafter\def\csname cvd@ext1.ext1|paired_diff_default|audioseal_base|chatterbox|P2\endcsname{300}
\expandafter\def\csname cv@ext1.ext1|paired_diff_default|audioseal_base|chatterbox|P2+A\endcsname{0.0}
\expandafter\def\csname cvlo@ext1.ext1|paired_diff_default|audioseal_base|chatterbox|P2+A\endcsname{0.0}
\expandafter\def\csname cvhi@ext1.ext1|paired_diff_default|audioseal_base|chatterbox|P2+A\endcsname{0.0}
\expandafter\def\csname cvd@ext1.ext1|paired_diff_default|audioseal_base|chatterbox|P2+A\endcsname{300}
\expandafter\def\csname cv@ext1.ext1|paired_diff_default|audioseal_base|chatterbox|P3\endcsname{-0.3}
\expandafter\def\csname cvlo@ext1.ext1|paired_diff_default|audioseal_base|chatterbox|P3\endcsname{-2.7}
\expandafter\def\csname cvhi@ext1.ext1|paired_diff_default|audioseal_base|chatterbox|P3\endcsname{2.0}
\expandafter\def\csname cvd@ext1.ext1|paired_diff_default|audioseal_base|chatterbox|P3\endcsname{300}
\expandafter\def\csname cv@ext1.ext1|paired_diff_default|audioseal_base|chatterbox|P3+A\endcsname{0.0}
\expandafter\def\csname cvlo@ext1.ext1|paired_diff_default|audioseal_base|chatterbox|P3+A\endcsname{0.0}
\expandafter\def\csname cvhi@ext1.ext1|paired_diff_default|audioseal_base|chatterbox|P3+A\endcsname{0.0}
\expandafter\def\csname cvd@ext1.ext1|paired_diff_default|audioseal_base|chatterbox|P3+A\endcsname{300}
\expandafter\def\csname cv@ext1.ext1|paired_diff_default|audioseal_base|chatterbox|P4a\endcsname{0.0}
\expandafter\def\csname cvlo@ext1.ext1|paired_diff_default|audioseal_base|chatterbox|P4a\endcsname{0.0}
\expandafter\def\csname cvhi@ext1.ext1|paired_diff_default|audioseal_base|chatterbox|P4a\endcsname{0.0}
\expandafter\def\csname cvd@ext1.ext1|paired_diff_default|audioseal_base|chatterbox|P4a\endcsname{300}
\expandafter\def\csname cv@ext1.ext1|paired_diff_default|audioseal_base|chatterbox|P4a+A\endcsname{0.0}
\expandafter\def\csname cvlo@ext1.ext1|paired_diff_default|audioseal_base|chatterbox|P4a+A\endcsname{0.0}
\expandafter\def\csname cvhi@ext1.ext1|paired_diff_default|audioseal_base|chatterbox|P4a+A\endcsname{0.0}
\expandafter\def\csname cvd@ext1.ext1|paired_diff_default|audioseal_base|chatterbox|P4a+A\endcsname{300}
\expandafter\def\csname cv@ext1.ext1|paired_diff_default|audioseal_base|chatterbox|clean\endcsname{0.0}
\expandafter\def\csname cvlo@ext1.ext1|paired_diff_default|audioseal_base|chatterbox|clean\endcsname{0.0}
\expandafter\def\csname cvhi@ext1.ext1|paired_diff_default|audioseal_base|chatterbox|clean\endcsname{0.0}
\expandafter\def\csname cvd@ext1.ext1|paired_diff_default|audioseal_base|chatterbox|clean\endcsname{300}
\expandafter\def\csname cv@ext1.ext1|paired_diff_default|audioseal_base|cosyvoice2|C0\endcsname{0.0}
\expandafter\def\csname cvlo@ext1.ext1|paired_diff_default|audioseal_base|cosyvoice2|C0\endcsname{0.0}
\expandafter\def\csname cvhi@ext1.ext1|paired_diff_default|audioseal_base|cosyvoice2|C0\endcsname{0.0}
\expandafter\def\csname cvd@ext1.ext1|paired_diff_default|audioseal_base|cosyvoice2|C0\endcsname{300}
\expandafter\def\csname cv@ext1.ext1|paired_diff_default|audioseal_base|cosyvoice2|C1b\endcsname{0.0}
\expandafter\def\csname cvlo@ext1.ext1|paired_diff_default|audioseal_base|cosyvoice2|C1b\endcsname{0.0}
\expandafter\def\csname cvhi@ext1.ext1|paired_diff_default|audioseal_base|cosyvoice2|C1b\endcsname{0.0}
\expandafter\def\csname cvd@ext1.ext1|paired_diff_default|audioseal_base|cosyvoice2|C1b\endcsname{300}
\expandafter\def\csname cv@ext1.ext1|paired_diff_default|audioseal_base|cosyvoice2|P1\endcsname{1.7}
\expandafter\def\csname cvlo@ext1.ext1|paired_diff_default|audioseal_base|cosyvoice2|P1\endcsname{-1.3}
\expandafter\def\csname cvhi@ext1.ext1|paired_diff_default|audioseal_base|cosyvoice2|P1\endcsname{4.7}
\expandafter\def\csname cvd@ext1.ext1|paired_diff_default|audioseal_base|cosyvoice2|P1\endcsname{300}
\expandafter\def\csname cv@ext1.ext1|paired_diff_default|audioseal_base|cosyvoice2|P1+A\endcsname{-0.3}
\expandafter\def\csname cvlo@ext1.ext1|paired_diff_default|audioseal_base|cosyvoice2|P1+A\endcsname{-1.0}
\expandafter\def\csname cvhi@ext1.ext1|paired_diff_default|audioseal_base|cosyvoice2|P1+A\endcsname{0.0}
\expandafter\def\csname cvd@ext1.ext1|paired_diff_default|audioseal_base|cosyvoice2|P1+A\endcsname{300}
\expandafter\def\csname cv@ext1.ext1|paired_diff_default|audioseal_base|cosyvoice2|P2\endcsname{-11.7}
\expandafter\def\csname cvlo@ext1.ext1|paired_diff_default|audioseal_base|cosyvoice2|P2\endcsname{-21.2}
\expandafter\def\csname cvhi@ext1.ext1|paired_diff_default|audioseal_base|cosyvoice2|P2\endcsname{-2.0}
\expandafter\def\csname cvd@ext1.ext1|paired_diff_default|audioseal_base|cosyvoice2|P2\endcsname{300}
\expandafter\def\csname cv@ext1.ext1|paired_diff_default|audioseal_base|cosyvoice2|P2+A\endcsname{0.0}
\expandafter\def\csname cvlo@ext1.ext1|paired_diff_default|audioseal_base|cosyvoice2|P2+A\endcsname{0.0}
\expandafter\def\csname cvhi@ext1.ext1|paired_diff_default|audioseal_base|cosyvoice2|P2+A\endcsname{0.0}
\expandafter\def\csname cvd@ext1.ext1|paired_diff_default|audioseal_base|cosyvoice2|P2+A\endcsname{300}
\expandafter\def\csname cv@ext1.ext1|paired_diff_default|audioseal_base|cosyvoice2|P3\endcsname{3.3}
\expandafter\def\csname cvlo@ext1.ext1|paired_diff_default|audioseal_base|cosyvoice2|P3\endcsname{0.7}
\expandafter\def\csname cvhi@ext1.ext1|paired_diff_default|audioseal_base|cosyvoice2|P3\endcsname{6.3}
\expandafter\def\csname cvd@ext1.ext1|paired_diff_default|audioseal_base|cosyvoice2|P3\endcsname{300}
\expandafter\def\csname cv@ext1.ext1|paired_diff_default|audioseal_base|cosyvoice2|P3+A\endcsname{0.0}
\expandafter\def\csname cvlo@ext1.ext1|paired_diff_default|audioseal_base|cosyvoice2|P3+A\endcsname{0.0}
\expandafter\def\csname cvhi@ext1.ext1|paired_diff_default|audioseal_base|cosyvoice2|P3+A\endcsname{0.0}
\expandafter\def\csname cvd@ext1.ext1|paired_diff_default|audioseal_base|cosyvoice2|P3+A\endcsname{300}
\expandafter\def\csname cv@ext1.ext1|paired_diff_default|audioseal_base|cosyvoice2|P4a\endcsname{0.0}
\expandafter\def\csname cvlo@ext1.ext1|paired_diff_default|audioseal_base|cosyvoice2|P4a\endcsname{0.0}
\expandafter\def\csname cvhi@ext1.ext1|paired_diff_default|audioseal_base|cosyvoice2|P4a\endcsname{0.0}
\expandafter\def\csname cvd@ext1.ext1|paired_diff_default|audioseal_base|cosyvoice2|P4a\endcsname{300}
\expandafter\def\csname cv@ext1.ext1|paired_diff_default|audioseal_base|cosyvoice2|P4a+A\endcsname{0.0}
\expandafter\def\csname cvlo@ext1.ext1|paired_diff_default|audioseal_base|cosyvoice2|P4a+A\endcsname{0.0}
\expandafter\def\csname cvhi@ext1.ext1|paired_diff_default|audioseal_base|cosyvoice2|P4a+A\endcsname{0.0}
\expandafter\def\csname cvd@ext1.ext1|paired_diff_default|audioseal_base|cosyvoice2|P4a+A\endcsname{300}
\expandafter\def\csname cv@ext1.ext1|paired_diff_default|audioseal_base|cosyvoice2|clean\endcsname{0.0}
\expandafter\def\csname cvlo@ext1.ext1|paired_diff_default|audioseal_base|cosyvoice2|clean\endcsname{0.0}
\expandafter\def\csname cvhi@ext1.ext1|paired_diff_default|audioseal_base|cosyvoice2|clean\endcsname{0.0}
\expandafter\def\csname cvd@ext1.ext1|paired_diff_default|audioseal_base|cosyvoice2|clean\endcsname{300}
\expandafter\def\csname cv@ext1.ext1|paired_diff_default|audioseal_base|f5tts|C0\endcsname{0.0}
\expandafter\def\csname cvlo@ext1.ext1|paired_diff_default|audioseal_base|f5tts|C0\endcsname{0.0}
\expandafter\def\csname cvhi@ext1.ext1|paired_diff_default|audioseal_base|f5tts|C0\endcsname{0.0}
\expandafter\def\csname cvd@ext1.ext1|paired_diff_default|audioseal_base|f5tts|C0\endcsname{298}
\expandafter\def\csname cv@ext1.ext1|paired_diff_default|audioseal_base|f5tts|C1b\endcsname{0.0}
\expandafter\def\csname cvlo@ext1.ext1|paired_diff_default|audioseal_base|f5tts|C1b\endcsname{0.0}
\expandafter\def\csname cvhi@ext1.ext1|paired_diff_default|audioseal_base|f5tts|C1b\endcsname{0.0}
\expandafter\def\csname cvd@ext1.ext1|paired_diff_default|audioseal_base|f5tts|C1b\endcsname{298}
\expandafter\def\csname cv@ext1.ext1|paired_diff_default|audioseal_base|f5tts|P1\endcsname{1.0}
\expandafter\def\csname cvlo@ext1.ext1|paired_diff_default|audioseal_base|f5tts|P1\endcsname{-2.0}
\expandafter\def\csname cvhi@ext1.ext1|paired_diff_default|audioseal_base|f5tts|P1\endcsname{4.3}
\expandafter\def\csname cvd@ext1.ext1|paired_diff_default|audioseal_base|f5tts|P1\endcsname{298}
\expandafter\def\csname cv@ext1.ext1|paired_diff_default|audioseal_base|f5tts|P1+A\endcsname{-0.3}
\expandafter\def\csname cvlo@ext1.ext1|paired_diff_default|audioseal_base|f5tts|P1+A\endcsname{-1.0}
\expandafter\def\csname cvhi@ext1.ext1|paired_diff_default|audioseal_base|f5tts|P1+A\endcsname{0.0}
\expandafter\def\csname cvd@ext1.ext1|paired_diff_default|audioseal_base|f5tts|P1+A\endcsname{298}
\expandafter\def\csname cv@ext1.ext1|paired_diff_default|audioseal_base|f5tts|P2\endcsname{-34.6}
\expandafter\def\csname cvlo@ext1.ext1|paired_diff_default|audioseal_base|f5tts|P2\endcsname{-41.9}
\expandafter\def\csname cvhi@ext1.ext1|paired_diff_default|audioseal_base|f5tts|P2\endcsname{-27.1}
\expandafter\def\csname cvd@ext1.ext1|paired_diff_default|audioseal_base|f5tts|P2\endcsname{298}
\expandafter\def\csname cv@ext1.ext1|paired_diff_default|audioseal_base|f5tts|P2+A\endcsname{0.3}
\expandafter\def\csname cvlo@ext1.ext1|paired_diff_default|audioseal_base|f5tts|P2+A\endcsname{0.0}
\expandafter\def\csname cvhi@ext1.ext1|paired_diff_default|audioseal_base|f5tts|P2+A\endcsname{1.0}
\expandafter\def\csname cvd@ext1.ext1|paired_diff_default|audioseal_base|f5tts|P2+A\endcsname{298}
\expandafter\def\csname cv@ext1.ext1|paired_diff_default|audioseal_base|f5tts|P3\endcsname{-2.0}
\expandafter\def\csname cvlo@ext1.ext1|paired_diff_default|audioseal_base|f5tts|P3\endcsname{-5.1}
\expandafter\def\csname cvhi@ext1.ext1|paired_diff_default|audioseal_base|f5tts|P3\endcsname{1.0}
\expandafter\def\csname cvd@ext1.ext1|paired_diff_default|audioseal_base|f5tts|P3\endcsname{298}
\expandafter\def\csname cv@ext1.ext1|paired_diff_default|audioseal_base|f5tts|P3+A\endcsname{0.0}
\expandafter\def\csname cvlo@ext1.ext1|paired_diff_default|audioseal_base|f5tts|P3+A\endcsname{0.0}
\expandafter\def\csname cvhi@ext1.ext1|paired_diff_default|audioseal_base|f5tts|P3+A\endcsname{0.0}
\expandafter\def\csname cvd@ext1.ext1|paired_diff_default|audioseal_base|f5tts|P3+A\endcsname{298}
\expandafter\def\csname cv@ext1.ext1|paired_diff_default|audioseal_base|f5tts|P4a\endcsname{0.3}
\expandafter\def\csname cvlo@ext1.ext1|paired_diff_default|audioseal_base|f5tts|P4a\endcsname{0.0}
\expandafter\def\csname cvhi@ext1.ext1|paired_diff_default|audioseal_base|f5tts|P4a\endcsname{1.0}
\expandafter\def\csname cvd@ext1.ext1|paired_diff_default|audioseal_base|f5tts|P4a\endcsname{298}
\expandafter\def\csname cv@ext1.ext1|paired_diff_default|audioseal_base|f5tts|P4a+A\endcsname{0.0}
\expandafter\def\csname cvlo@ext1.ext1|paired_diff_default|audioseal_base|f5tts|P4a+A\endcsname{0.0}
\expandafter\def\csname cvhi@ext1.ext1|paired_diff_default|audioseal_base|f5tts|P4a+A\endcsname{0.0}
\expandafter\def\csname cvd@ext1.ext1|paired_diff_default|audioseal_base|f5tts|P4a+A\endcsname{298}
\expandafter\def\csname cv@ext1.ext1|paired_diff_default|audioseal_base|f5tts|clean\endcsname{0.0}
\expandafter\def\csname cvlo@ext1.ext1|paired_diff_default|audioseal_base|f5tts|clean\endcsname{0.0}
\expandafter\def\csname cvhi@ext1.ext1|paired_diff_default|audioseal_base|f5tts|clean\endcsname{0.0}
\expandafter\def\csname cvd@ext1.ext1|paired_diff_default|audioseal_base|f5tts|clean\endcsname{298}
\expandafter\def\csname cv@ext1.ext1|paired_diff_default|audioseal_streaming_a0.5|chatterbox|C0\endcsname{0.0}
\expandafter\def\csname cvlo@ext1.ext1|paired_diff_default|audioseal_streaming_a0.5|chatterbox|C0\endcsname{0.0}
\expandafter\def\csname cvhi@ext1.ext1|paired_diff_default|audioseal_streaming_a0.5|chatterbox|C0\endcsname{0.0}
\expandafter\def\csname cvd@ext1.ext1|paired_diff_default|audioseal_streaming_a0.5|chatterbox|C0\endcsname{300}
\expandafter\def\csname cv@ext1.ext1|paired_diff_default|audioseal_streaming_a0.5|chatterbox|P1\endcsname{0.0}
\expandafter\def\csname cvlo@ext1.ext1|paired_diff_default|audioseal_streaming_a0.5|chatterbox|P1\endcsname{0.0}
\expandafter\def\csname cvhi@ext1.ext1|paired_diff_default|audioseal_streaming_a0.5|chatterbox|P1\endcsname{0.0}
\expandafter\def\csname cvd@ext1.ext1|paired_diff_default|audioseal_streaming_a0.5|chatterbox|P1\endcsname{300}
\expandafter\def\csname cv@ext1.ext1|paired_diff_default|audioseal_streaming_a0.5|chatterbox|P1+A\endcsname{0.0}
\expandafter\def\csname cvlo@ext1.ext1|paired_diff_default|audioseal_streaming_a0.5|chatterbox|P1+A\endcsname{0.0}
\expandafter\def\csname cvhi@ext1.ext1|paired_diff_default|audioseal_streaming_a0.5|chatterbox|P1+A\endcsname{0.0}
\expandafter\def\csname cvd@ext1.ext1|paired_diff_default|audioseal_streaming_a0.5|chatterbox|P1+A\endcsname{300}
\expandafter\def\csname cv@ext1.ext1|paired_diff_default|audioseal_streaming_a0.5|chatterbox|P2\endcsname{41.0}
\expandafter\def\csname cvlo@ext1.ext1|paired_diff_default|audioseal_streaming_a0.5|chatterbox|P2\endcsname{34.5}
\expandafter\def\csname cvhi@ext1.ext1|paired_diff_default|audioseal_streaming_a0.5|chatterbox|P2\endcsname{47.3}
\expandafter\def\csname cvd@ext1.ext1|paired_diff_default|audioseal_streaming_a0.5|chatterbox|P2\endcsname{300}
\expandafter\def\csname cv@ext1.ext1|paired_diff_default|audioseal_streaming_a0.5|chatterbox|P2+A\endcsname{0.0}
\expandafter\def\csname cvlo@ext1.ext1|paired_diff_default|audioseal_streaming_a0.5|chatterbox|P2+A\endcsname{0.0}
\expandafter\def\csname cvhi@ext1.ext1|paired_diff_default|audioseal_streaming_a0.5|chatterbox|P2+A\endcsname{0.0}
\expandafter\def\csname cvd@ext1.ext1|paired_diff_default|audioseal_streaming_a0.5|chatterbox|P2+A\endcsname{300}
\expandafter\def\csname cv@ext1.ext1|paired_diff_default|audioseal_streaming_a0.5|chatterbox|P3\endcsname{0.0}
\expandafter\def\csname cvlo@ext1.ext1|paired_diff_default|audioseal_streaming_a0.5|chatterbox|P3\endcsname{0.0}
\expandafter\def\csname cvhi@ext1.ext1|paired_diff_default|audioseal_streaming_a0.5|chatterbox|P3\endcsname{0.0}
\expandafter\def\csname cvd@ext1.ext1|paired_diff_default|audioseal_streaming_a0.5|chatterbox|P3\endcsname{300}
\expandafter\def\csname cv@ext1.ext1|paired_diff_default|audioseal_streaming_a0.5|chatterbox|P3+A\endcsname{0.0}
\expandafter\def\csname cvlo@ext1.ext1|paired_diff_default|audioseal_streaming_a0.5|chatterbox|P3+A\endcsname{0.0}
\expandafter\def\csname cvhi@ext1.ext1|paired_diff_default|audioseal_streaming_a0.5|chatterbox|P3+A\endcsname{0.0}
\expandafter\def\csname cvd@ext1.ext1|paired_diff_default|audioseal_streaming_a0.5|chatterbox|P3+A\endcsname{300}
\expandafter\def\csname cv@ext1.ext1|paired_diff_default|audioseal_streaming_a0.5|chatterbox|P4a\endcsname{0.0}
\expandafter\def\csname cvlo@ext1.ext1|paired_diff_default|audioseal_streaming_a0.5|chatterbox|P4a\endcsname{0.0}
\expandafter\def\csname cvhi@ext1.ext1|paired_diff_default|audioseal_streaming_a0.5|chatterbox|P4a\endcsname{0.0}
\expandafter\def\csname cvd@ext1.ext1|paired_diff_default|audioseal_streaming_a0.5|chatterbox|P4a\endcsname{300}
\expandafter\def\csname cv@ext1.ext1|paired_diff_default|audioseal_streaming_a0.5|chatterbox|P4a+A\endcsname{0.0}
\expandafter\def\csname cvlo@ext1.ext1|paired_diff_default|audioseal_streaming_a0.5|chatterbox|P4a+A\endcsname{0.0}
\expandafter\def\csname cvhi@ext1.ext1|paired_diff_default|audioseal_streaming_a0.5|chatterbox|P4a+A\endcsname{0.0}
\expandafter\def\csname cvd@ext1.ext1|paired_diff_default|audioseal_streaming_a0.5|chatterbox|P4a+A\endcsname{300}
\expandafter\def\csname cv@ext1.ext1|paired_diff_default|audioseal_streaming_a0.5|chatterbox|clean\endcsname{0.0}
\expandafter\def\csname cvlo@ext1.ext1|paired_diff_default|audioseal_streaming_a0.5|chatterbox|clean\endcsname{0.0}
\expandafter\def\csname cvhi@ext1.ext1|paired_diff_default|audioseal_streaming_a0.5|chatterbox|clean\endcsname{0.0}
\expandafter\def\csname cvd@ext1.ext1|paired_diff_default|audioseal_streaming_a0.5|chatterbox|clean\endcsname{300}
\expandafter\def\csname cv@ext1.ext1|paired_diff_default|audioseal_streaming_a0.5|cosyvoice2|C0\endcsname{0.0}
\expandafter\def\csname cvlo@ext1.ext1|paired_diff_default|audioseal_streaming_a0.5|cosyvoice2|C0\endcsname{0.0}
\expandafter\def\csname cvhi@ext1.ext1|paired_diff_default|audioseal_streaming_a0.5|cosyvoice2|C0\endcsname{0.0}
\expandafter\def\csname cvd@ext1.ext1|paired_diff_default|audioseal_streaming_a0.5|cosyvoice2|C0\endcsname{300}
\expandafter\def\csname cv@ext1.ext1|paired_diff_default|audioseal_streaming_a0.5|cosyvoice2|P1\endcsname{0.0}
\expandafter\def\csname cvlo@ext1.ext1|paired_diff_default|audioseal_streaming_a0.5|cosyvoice2|P1\endcsname{0.0}
\expandafter\def\csname cvhi@ext1.ext1|paired_diff_default|audioseal_streaming_a0.5|cosyvoice2|P1\endcsname{0.0}
\expandafter\def\csname cvd@ext1.ext1|paired_diff_default|audioseal_streaming_a0.5|cosyvoice2|P1\endcsname{300}
\expandafter\def\csname cv@ext1.ext1|paired_diff_default|audioseal_streaming_a0.5|cosyvoice2|P1+A\endcsname{0.0}
\expandafter\def\csname cvlo@ext1.ext1|paired_diff_default|audioseal_streaming_a0.5|cosyvoice2|P1+A\endcsname{0.0}
\expandafter\def\csname cvhi@ext1.ext1|paired_diff_default|audioseal_streaming_a0.5|cosyvoice2|P1+A\endcsname{0.0}
\expandafter\def\csname cvd@ext1.ext1|paired_diff_default|audioseal_streaming_a0.5|cosyvoice2|P1+A\endcsname{300}
\expandafter\def\csname cv@ext1.ext1|paired_diff_default|audioseal_streaming_a0.5|cosyvoice2|P2\endcsname{55.0}
\expandafter\def\csname cvlo@ext1.ext1|paired_diff_default|audioseal_streaming_a0.5|cosyvoice2|P2\endcsname{48.7}
\expandafter\def\csname cvhi@ext1.ext1|paired_diff_default|audioseal_streaming_a0.5|cosyvoice2|P2\endcsname{60.8}
\expandafter\def\csname cvd@ext1.ext1|paired_diff_default|audioseal_streaming_a0.5|cosyvoice2|P2\endcsname{300}
\expandafter\def\csname cv@ext1.ext1|paired_diff_default|audioseal_streaming_a0.5|cosyvoice2|P2+A\endcsname{0.0}
\expandafter\def\csname cvlo@ext1.ext1|paired_diff_default|audioseal_streaming_a0.5|cosyvoice2|P2+A\endcsname{0.0}
\expandafter\def\csname cvhi@ext1.ext1|paired_diff_default|audioseal_streaming_a0.5|cosyvoice2|P2+A\endcsname{0.0}
\expandafter\def\csname cvd@ext1.ext1|paired_diff_default|audioseal_streaming_a0.5|cosyvoice2|P2+A\endcsname{300}
\expandafter\def\csname cv@ext1.ext1|paired_diff_default|audioseal_streaming_a0.5|cosyvoice2|P3\endcsname{0.0}
\expandafter\def\csname cvlo@ext1.ext1|paired_diff_default|audioseal_streaming_a0.5|cosyvoice2|P3\endcsname{0.0}
\expandafter\def\csname cvhi@ext1.ext1|paired_diff_default|audioseal_streaming_a0.5|cosyvoice2|P3\endcsname{0.0}
\expandafter\def\csname cvd@ext1.ext1|paired_diff_default|audioseal_streaming_a0.5|cosyvoice2|P3\endcsname{300}
\expandafter\def\csname cv@ext1.ext1|paired_diff_default|audioseal_streaming_a0.5|cosyvoice2|P3+A\endcsname{0.0}
\expandafter\def\csname cvlo@ext1.ext1|paired_diff_default|audioseal_streaming_a0.5|cosyvoice2|P3+A\endcsname{0.0}
\expandafter\def\csname cvhi@ext1.ext1|paired_diff_default|audioseal_streaming_a0.5|cosyvoice2|P3+A\endcsname{0.0}
\expandafter\def\csname cvd@ext1.ext1|paired_diff_default|audioseal_streaming_a0.5|cosyvoice2|P3+A\endcsname{300}
\expandafter\def\csname cv@ext1.ext1|paired_diff_default|audioseal_streaming_a0.5|cosyvoice2|P4a\endcsname{0.0}
\expandafter\def\csname cvlo@ext1.ext1|paired_diff_default|audioseal_streaming_a0.5|cosyvoice2|P4a\endcsname{0.0}
\expandafter\def\csname cvhi@ext1.ext1|paired_diff_default|audioseal_streaming_a0.5|cosyvoice2|P4a\endcsname{0.0}
\expandafter\def\csname cvd@ext1.ext1|paired_diff_default|audioseal_streaming_a0.5|cosyvoice2|P4a\endcsname{300}
\expandafter\def\csname cv@ext1.ext1|paired_diff_default|audioseal_streaming_a0.5|cosyvoice2|P4a+A\endcsname{0.0}
\expandafter\def\csname cvlo@ext1.ext1|paired_diff_default|audioseal_streaming_a0.5|cosyvoice2|P4a+A\endcsname{0.0}
\expandafter\def\csname cvhi@ext1.ext1|paired_diff_default|audioseal_streaming_a0.5|cosyvoice2|P4a+A\endcsname{0.0}
\expandafter\def\csname cvd@ext1.ext1|paired_diff_default|audioseal_streaming_a0.5|cosyvoice2|P4a+A\endcsname{300}
\expandafter\def\csname cv@ext1.ext1|paired_diff_default|audioseal_streaming_a0.5|cosyvoice2|clean\endcsname{0.0}
\expandafter\def\csname cvlo@ext1.ext1|paired_diff_default|audioseal_streaming_a0.5|cosyvoice2|clean\endcsname{0.0}
\expandafter\def\csname cvhi@ext1.ext1|paired_diff_default|audioseal_streaming_a0.5|cosyvoice2|clean\endcsname{0.0}
\expandafter\def\csname cvd@ext1.ext1|paired_diff_default|audioseal_streaming_a0.5|cosyvoice2|clean\endcsname{300}
\expandafter\def\csname cv@ext1.ext1|paired_diff_default|audioseal_streaming_a0.5|f5tts|C0\endcsname{0.0}
\expandafter\def\csname cvlo@ext1.ext1|paired_diff_default|audioseal_streaming_a0.5|f5tts|C0\endcsname{0.0}
\expandafter\def\csname cvhi@ext1.ext1|paired_diff_default|audioseal_streaming_a0.5|f5tts|C0\endcsname{0.0}
\expandafter\def\csname cvd@ext1.ext1|paired_diff_default|audioseal_streaming_a0.5|f5tts|C0\endcsname{298}
\expandafter\def\csname cv@ext1.ext1|paired_diff_default|audioseal_streaming_a0.5|f5tts|P1\endcsname{0.0}
\expandafter\def\csname cvlo@ext1.ext1|paired_diff_default|audioseal_streaming_a0.5|f5tts|P1\endcsname{0.0}
\expandafter\def\csname cvhi@ext1.ext1|paired_diff_default|audioseal_streaming_a0.5|f5tts|P1\endcsname{0.0}
\expandafter\def\csname cvd@ext1.ext1|paired_diff_default|audioseal_streaming_a0.5|f5tts|P1\endcsname{298}
\expandafter\def\csname cv@ext1.ext1|paired_diff_default|audioseal_streaming_a0.5|f5tts|P1+A\endcsname{0.0}
\expandafter\def\csname cvlo@ext1.ext1|paired_diff_default|audioseal_streaming_a0.5|f5tts|P1+A\endcsname{0.0}
\expandafter\def\csname cvhi@ext1.ext1|paired_diff_default|audioseal_streaming_a0.5|f5tts|P1+A\endcsname{0.0}
\expandafter\def\csname cvd@ext1.ext1|paired_diff_default|audioseal_streaming_a0.5|f5tts|P1+A\endcsname{298}
\expandafter\def\csname cv@ext1.ext1|paired_diff_default|audioseal_streaming_a0.5|f5tts|P2\endcsname{23.2}
\expandafter\def\csname cvlo@ext1.ext1|paired_diff_default|audioseal_streaming_a0.5|f5tts|P2\endcsname{16.4}
\expandafter\def\csname cvhi@ext1.ext1|paired_diff_default|audioseal_streaming_a0.5|f5tts|P2\endcsname{30.1}
\expandafter\def\csname cvd@ext1.ext1|paired_diff_default|audioseal_streaming_a0.5|f5tts|P2\endcsname{298}
\expandafter\def\csname cv@ext1.ext1|paired_diff_default|audioseal_streaming_a0.5|f5tts|P2+A\endcsname{0.0}
\expandafter\def\csname cvlo@ext1.ext1|paired_diff_default|audioseal_streaming_a0.5|f5tts|P2+A\endcsname{0.0}
\expandafter\def\csname cvhi@ext1.ext1|paired_diff_default|audioseal_streaming_a0.5|f5tts|P2+A\endcsname{0.0}
\expandafter\def\csname cvd@ext1.ext1|paired_diff_default|audioseal_streaming_a0.5|f5tts|P2+A\endcsname{298}
\expandafter\def\csname cv@ext1.ext1|paired_diff_default|audioseal_streaming_a0.5|f5tts|P3\endcsname{0.0}
\expandafter\def\csname cvlo@ext1.ext1|paired_diff_default|audioseal_streaming_a0.5|f5tts|P3\endcsname{0.0}
\expandafter\def\csname cvhi@ext1.ext1|paired_diff_default|audioseal_streaming_a0.5|f5tts|P3\endcsname{0.0}
\expandafter\def\csname cvd@ext1.ext1|paired_diff_default|audioseal_streaming_a0.5|f5tts|P3\endcsname{298}
\expandafter\def\csname cv@ext1.ext1|paired_diff_default|audioseal_streaming_a0.5|f5tts|P3+A\endcsname{0.0}
\expandafter\def\csname cvlo@ext1.ext1|paired_diff_default|audioseal_streaming_a0.5|f5tts|P3+A\endcsname{0.0}
\expandafter\def\csname cvhi@ext1.ext1|paired_diff_default|audioseal_streaming_a0.5|f5tts|P3+A\endcsname{0.0}
\expandafter\def\csname cvd@ext1.ext1|paired_diff_default|audioseal_streaming_a0.5|f5tts|P3+A\endcsname{298}
\expandafter\def\csname cv@ext1.ext1|paired_diff_default|audioseal_streaming_a0.5|f5tts|P4a\endcsname{0.0}
\expandafter\def\csname cvlo@ext1.ext1|paired_diff_default|audioseal_streaming_a0.5|f5tts|P4a\endcsname{0.0}
\expandafter\def\csname cvhi@ext1.ext1|paired_diff_default|audioseal_streaming_a0.5|f5tts|P4a\endcsname{0.0}
\expandafter\def\csname cvd@ext1.ext1|paired_diff_default|audioseal_streaming_a0.5|f5tts|P4a\endcsname{298}
\expandafter\def\csname cv@ext1.ext1|paired_diff_default|audioseal_streaming_a0.5|f5tts|P4a+A\endcsname{0.0}
\expandafter\def\csname cvlo@ext1.ext1|paired_diff_default|audioseal_streaming_a0.5|f5tts|P4a+A\endcsname{0.0}
\expandafter\def\csname cvhi@ext1.ext1|paired_diff_default|audioseal_streaming_a0.5|f5tts|P4a+A\endcsname{0.0}
\expandafter\def\csname cvd@ext1.ext1|paired_diff_default|audioseal_streaming_a0.5|f5tts|P4a+A\endcsname{298}
\expandafter\def\csname cv@ext1.ext1|paired_diff_default|audioseal_streaming_a0.5|f5tts|clean\endcsname{0.0}
\expandafter\def\csname cvlo@ext1.ext1|paired_diff_default|audioseal_streaming_a0.5|f5tts|clean\endcsname{0.0}
\expandafter\def\csname cvhi@ext1.ext1|paired_diff_default|audioseal_streaming_a0.5|f5tts|clean\endcsname{0.0}
\expandafter\def\csname cvd@ext1.ext1|paired_diff_default|audioseal_streaming_a0.5|f5tts|clean\endcsname{298}
\expandafter\def\csname cv@ext1.ext1|paired_diff_default|aware_tol9|chatterbox|C0\endcsname{0.0}
\expandafter\def\csname cvlo@ext1.ext1|paired_diff_default|aware_tol9|chatterbox|C0\endcsname{0.0}
\expandafter\def\csname cvhi@ext1.ext1|paired_diff_default|aware_tol9|chatterbox|C0\endcsname{0.0}
\expandafter\def\csname cvd@ext1.ext1|paired_diff_default|aware_tol9|chatterbox|C0\endcsname{300}
\expandafter\def\csname cv@ext1.ext1|paired_diff_default|aware_tol9|chatterbox|P1\endcsname{5.0}
\expandafter\def\csname cvlo@ext1.ext1|paired_diff_default|aware_tol9|chatterbox|P1\endcsname{-1.0}
\expandafter\def\csname cvhi@ext1.ext1|paired_diff_default|aware_tol9|chatterbox|P1\endcsname{10.9}
\expandafter\def\csname cvd@ext1.ext1|paired_diff_default|aware_tol9|chatterbox|P1\endcsname{300}
\expandafter\def\csname cv@ext1.ext1|paired_diff_default|aware_tol9|chatterbox|P1+A\endcsname{-2.3}
\expandafter\def\csname cvlo@ext1.ext1|paired_diff_default|aware_tol9|chatterbox|P1+A\endcsname{-9.5}
\expandafter\def\csname cvhi@ext1.ext1|paired_diff_default|aware_tol9|chatterbox|P1+A\endcsname{4.7}
\expandafter\def\csname cvd@ext1.ext1|paired_diff_default|aware_tol9|chatterbox|P1+A\endcsname{300}
\expandafter\def\csname cv@ext1.ext1|paired_diff_default|aware_tol9|chatterbox|P2\endcsname{7.7}
\expandafter\def\csname cvlo@ext1.ext1|paired_diff_default|aware_tol9|chatterbox|P2\endcsname{0.0}
\expandafter\def\csname cvhi@ext1.ext1|paired_diff_default|aware_tol9|chatterbox|P2\endcsname{15.8}
\expandafter\def\csname cvd@ext1.ext1|paired_diff_default|aware_tol9|chatterbox|P2\endcsname{300}
\expandafter\def\csname cv@ext1.ext1|paired_diff_default|aware_tol9|chatterbox|P2+A\endcsname{2.3}
\expandafter\def\csname cvlo@ext1.ext1|paired_diff_default|aware_tol9|chatterbox|P2+A\endcsname{-4.7}
\expandafter\def\csname cvhi@ext1.ext1|paired_diff_default|aware_tol9|chatterbox|P2+A\endcsname{9.4}
\expandafter\def\csname cvd@ext1.ext1|paired_diff_default|aware_tol9|chatterbox|P2+A\endcsname{300}
\expandafter\def\csname cv@ext1.ext1|paired_diff_default|aware_tol9|chatterbox|P3\endcsname{-8.0}
\expandafter\def\csname cvlo@ext1.ext1|paired_diff_default|aware_tol9|chatterbox|P3\endcsname{-14.8}
\expandafter\def\csname cvhi@ext1.ext1|paired_diff_default|aware_tol9|chatterbox|P3\endcsname{-1.3}
\expandafter\def\csname cvd@ext1.ext1|paired_diff_default|aware_tol9|chatterbox|P3\endcsname{300}
\expandafter\def\csname cv@ext1.ext1|paired_diff_default|aware_tol9|chatterbox|P3+A\endcsname{-7.0}
\expandafter\def\csname cvlo@ext1.ext1|paired_diff_default|aware_tol9|chatterbox|P3+A\endcsname{-14.4}
\expandafter\def\csname cvhi@ext1.ext1|paired_diff_default|aware_tol9|chatterbox|P3+A\endcsname{0.3}
\expandafter\def\csname cvd@ext1.ext1|paired_diff_default|aware_tol9|chatterbox|P3+A\endcsname{300}
\expandafter\def\csname cv@ext1.ext1|paired_diff_default|aware_tol9|chatterbox|P4a\endcsname{-1.7}
\expandafter\def\csname cvlo@ext1.ext1|paired_diff_default|aware_tol9|chatterbox|P4a\endcsname{-4.3}
\expandafter\def\csname cvhi@ext1.ext1|paired_diff_default|aware_tol9|chatterbox|P4a\endcsname{1.3}
\expandafter\def\csname cvd@ext1.ext1|paired_diff_default|aware_tol9|chatterbox|P4a\endcsname{300}
\expandafter\def\csname cv@ext1.ext1|paired_diff_default|aware_tol9|chatterbox|P4a+A\endcsname{-0.7}
\expandafter\def\csname cvlo@ext1.ext1|paired_diff_default|aware_tol9|chatterbox|P4a+A\endcsname{-4.7}
\expandafter\def\csname cvhi@ext1.ext1|paired_diff_default|aware_tol9|chatterbox|P4a+A\endcsname{3.4}
\expandafter\def\csname cvd@ext1.ext1|paired_diff_default|aware_tol9|chatterbox|P4a+A\endcsname{300}
\expandafter\def\csname cv@ext1.ext1|paired_diff_default|aware_tol9|chatterbox|clean\endcsname{0.0}
\expandafter\def\csname cvlo@ext1.ext1|paired_diff_default|aware_tol9|chatterbox|clean\endcsname{0.0}
\expandafter\def\csname cvhi@ext1.ext1|paired_diff_default|aware_tol9|chatterbox|clean\endcsname{0.0}
\expandafter\def\csname cvd@ext1.ext1|paired_diff_default|aware_tol9|chatterbox|clean\endcsname{300}
\expandafter\def\csname cv@ext1.ext1|paired_diff_default|aware_tol9|cosyvoice2|C0\endcsname{0.0}
\expandafter\def\csname cvlo@ext1.ext1|paired_diff_default|aware_tol9|cosyvoice2|C0\endcsname{0.0}
\expandafter\def\csname cvhi@ext1.ext1|paired_diff_default|aware_tol9|cosyvoice2|C0\endcsname{0.0}
\expandafter\def\csname cvd@ext1.ext1|paired_diff_default|aware_tol9|cosyvoice2|C0\endcsname{300}
\expandafter\def\csname cv@ext1.ext1|paired_diff_default|aware_tol9|cosyvoice2|P1\endcsname{8.0}
\expandafter\def\csname cvlo@ext1.ext1|paired_diff_default|aware_tol9|cosyvoice2|P1\endcsname{0.7}
\expandafter\def\csname cvhi@ext1.ext1|paired_diff_default|aware_tol9|cosyvoice2|P1\endcsname{15.4}
\expandafter\def\csname cvd@ext1.ext1|paired_diff_default|aware_tol9|cosyvoice2|P1\endcsname{300}
\expandafter\def\csname cv@ext1.ext1|paired_diff_default|aware_tol9|cosyvoice2|P1+A\endcsname{6.3}
\expandafter\def\csname cvlo@ext1.ext1|paired_diff_default|aware_tol9|cosyvoice2|P1+A\endcsname{-1.3}
\expandafter\def\csname cvhi@ext1.ext1|paired_diff_default|aware_tol9|cosyvoice2|P1+A\endcsname{14.1}
\expandafter\def\csname cvd@ext1.ext1|paired_diff_default|aware_tol9|cosyvoice2|P1+A\endcsname{300}
\expandafter\def\csname cv@ext1.ext1|paired_diff_default|aware_tol9|cosyvoice2|P2\endcsname{9.7}
\expandafter\def\csname cvlo@ext1.ext1|paired_diff_default|aware_tol9|cosyvoice2|P2\endcsname{1.3}
\expandafter\def\csname cvhi@ext1.ext1|paired_diff_default|aware_tol9|cosyvoice2|P2\endcsname{18.1}
\expandafter\def\csname cvd@ext1.ext1|paired_diff_default|aware_tol9|cosyvoice2|P2\endcsname{300}
\expandafter\def\csname cv@ext1.ext1|paired_diff_default|aware_tol9|cosyvoice2|P2+A\endcsname{7.0}
\expandafter\def\csname cvlo@ext1.ext1|paired_diff_default|aware_tol9|cosyvoice2|P2+A\endcsname{0.0}
\expandafter\def\csname cvhi@ext1.ext1|paired_diff_default|aware_tol9|cosyvoice2|P2+A\endcsname{14.6}
\expandafter\def\csname cvd@ext1.ext1|paired_diff_default|aware_tol9|cosyvoice2|P2+A\endcsname{300}
\expandafter\def\csname cv@ext1.ext1|paired_diff_default|aware_tol9|cosyvoice2|P3\endcsname{-10.3}
\expandafter\def\csname cvlo@ext1.ext1|paired_diff_default|aware_tol9|cosyvoice2|P3\endcsname{-18.4}
\expandafter\def\csname cvhi@ext1.ext1|paired_diff_default|aware_tol9|cosyvoice2|P3\endcsname{-2.0}
\expandafter\def\csname cvd@ext1.ext1|paired_diff_default|aware_tol9|cosyvoice2|P3\endcsname{300}
\expandafter\def\csname cv@ext1.ext1|paired_diff_default|aware_tol9|cosyvoice2|P3+A\endcsname{-6.7}
\expandafter\def\csname cvlo@ext1.ext1|paired_diff_default|aware_tol9|cosyvoice2|P3+A\endcsname{-15.6}
\expandafter\def\csname cvhi@ext1.ext1|paired_diff_default|aware_tol9|cosyvoice2|P3+A\endcsname{2.4}
\expandafter\def\csname cvd@ext1.ext1|paired_diff_default|aware_tol9|cosyvoice2|P3+A\endcsname{300}
\expandafter\def\csname cv@ext1.ext1|paired_diff_default|aware_tol9|cosyvoice2|P4a\endcsname{-0.7}
\expandafter\def\csname cvlo@ext1.ext1|paired_diff_default|aware_tol9|cosyvoice2|P4a\endcsname{-3.6}
\expandafter\def\csname cvhi@ext1.ext1|paired_diff_default|aware_tol9|cosyvoice2|P4a\endcsname{2.6}
\expandafter\def\csname cvd@ext1.ext1|paired_diff_default|aware_tol9|cosyvoice2|P4a\endcsname{300}
\expandafter\def\csname cv@ext1.ext1|paired_diff_default|aware_tol9|cosyvoice2|P4a+A\endcsname{-3.3}
\expandafter\def\csname cvlo@ext1.ext1|paired_diff_default|aware_tol9|cosyvoice2|P4a+A\endcsname{-7.3}
\expandafter\def\csname cvhi@ext1.ext1|paired_diff_default|aware_tol9|cosyvoice2|P4a+A\endcsname{0.7}
\expandafter\def\csname cvd@ext1.ext1|paired_diff_default|aware_tol9|cosyvoice2|P4a+A\endcsname{300}
\expandafter\def\csname cv@ext1.ext1|paired_diff_default|aware_tol9|cosyvoice2|clean\endcsname{0.0}
\expandafter\def\csname cvlo@ext1.ext1|paired_diff_default|aware_tol9|cosyvoice2|clean\endcsname{0.0}
\expandafter\def\csname cvhi@ext1.ext1|paired_diff_default|aware_tol9|cosyvoice2|clean\endcsname{0.0}
\expandafter\def\csname cvd@ext1.ext1|paired_diff_default|aware_tol9|cosyvoice2|clean\endcsname{300}
\expandafter\def\csname cv@ext1.ext1|paired_diff_default|aware_tol9|f5tts|C0\endcsname{0.0}
\expandafter\def\csname cvlo@ext1.ext1|paired_diff_default|aware_tol9|f5tts|C0\endcsname{0.0}
\expandafter\def\csname cvhi@ext1.ext1|paired_diff_default|aware_tol9|f5tts|C0\endcsname{0.0}
\expandafter\def\csname cvd@ext1.ext1|paired_diff_default|aware_tol9|f5tts|C0\endcsname{298}
\expandafter\def\csname cv@ext1.ext1|paired_diff_default|aware_tol9|f5tts|P1\endcsname{-6.4}
\expandafter\def\csname cvlo@ext1.ext1|paired_diff_default|aware_tol9|f5tts|P1\endcsname{-13.3}
\expandafter\def\csname cvhi@ext1.ext1|paired_diff_default|aware_tol9|f5tts|P1\endcsname{0.3}
\expandafter\def\csname cvd@ext1.ext1|paired_diff_default|aware_tol9|f5tts|P1\endcsname{298}
\expandafter\def\csname cv@ext1.ext1|paired_diff_default|aware_tol9|f5tts|P1+A\endcsname{-10.1}
\expandafter\def\csname cvlo@ext1.ext1|paired_diff_default|aware_tol9|f5tts|P1+A\endcsname{-17.6}
\expandafter\def\csname cvhi@ext1.ext1|paired_diff_default|aware_tol9|f5tts|P1+A\endcsname{-2.6}
\expandafter\def\csname cvd@ext1.ext1|paired_diff_default|aware_tol9|f5tts|P1+A\endcsname{298}
\expandafter\def\csname cv@ext1.ext1|paired_diff_default|aware_tol9|f5tts|P2\endcsname{-3.0}
\expandafter\def\csname cvlo@ext1.ext1|paired_diff_default|aware_tol9|f5tts|P2\endcsname{-11.2}
\expandafter\def\csname cvhi@ext1.ext1|paired_diff_default|aware_tol9|f5tts|P2\endcsname{5.7}
\expandafter\def\csname cvd@ext1.ext1|paired_diff_default|aware_tol9|f5tts|P2\endcsname{298}
\expandafter\def\csname cv@ext1.ext1|paired_diff_default|aware_tol9|f5tts|P2+A\endcsname{-5.0}
\expandafter\def\csname cvlo@ext1.ext1|paired_diff_default|aware_tol9|f5tts|P2+A\endcsname{-12.8}
\expandafter\def\csname cvhi@ext1.ext1|paired_diff_default|aware_tol9|f5tts|P2+A\endcsname{3.0}
\expandafter\def\csname cvd@ext1.ext1|paired_diff_default|aware_tol9|f5tts|P2+A\endcsname{298}
\expandafter\def\csname cv@ext1.ext1|paired_diff_default|aware_tol9|f5tts|P3\endcsname{-12.1}
\expandafter\def\csname cvlo@ext1.ext1|paired_diff_default|aware_tol9|f5tts|P3\endcsname{-19.3}
\expandafter\def\csname cvhi@ext1.ext1|paired_diff_default|aware_tol9|f5tts|P3\endcsname{-4.4}
\expandafter\def\csname cvd@ext1.ext1|paired_diff_default|aware_tol9|f5tts|P3\endcsname{298}
\expandafter\def\csname cv@ext1.ext1|paired_diff_default|aware_tol9|f5tts|P3+A\endcsname{-14.4}
\expandafter\def\csname cvlo@ext1.ext1|paired_diff_default|aware_tol9|f5tts|P3+A\endcsname{-22.0}
\expandafter\def\csname cvhi@ext1.ext1|paired_diff_default|aware_tol9|f5tts|P3+A\endcsname{-6.8}
\expandafter\def\csname cvd@ext1.ext1|paired_diff_default|aware_tol9|f5tts|P3+A\endcsname{298}
\expandafter\def\csname cv@ext1.ext1|paired_diff_default|aware_tol9|f5tts|P4a\endcsname{-2.0}
\expandafter\def\csname cvlo@ext1.ext1|paired_diff_default|aware_tol9|f5tts|P4a\endcsname{-4.7}
\expandafter\def\csname cvhi@ext1.ext1|paired_diff_default|aware_tol9|f5tts|P4a\endcsname{0.7}
\expandafter\def\csname cvd@ext1.ext1|paired_diff_default|aware_tol9|f5tts|P4a\endcsname{298}
\expandafter\def\csname cv@ext1.ext1|paired_diff_default|aware_tol9|f5tts|P4a+A\endcsname{-2.7}
\expandafter\def\csname cvlo@ext1.ext1|paired_diff_default|aware_tol9|f5tts|P4a+A\endcsname{-6.3}
\expandafter\def\csname cvhi@ext1.ext1|paired_diff_default|aware_tol9|f5tts|P4a+A\endcsname{0.7}
\expandafter\def\csname cvd@ext1.ext1|paired_diff_default|aware_tol9|f5tts|P4a+A\endcsname{298}
\expandafter\def\csname cv@ext1.ext1|paired_diff_default|aware_tol9|f5tts|clean\endcsname{0.0}
\expandafter\def\csname cvlo@ext1.ext1|paired_diff_default|aware_tol9|f5tts|clean\endcsname{0.0}
\expandafter\def\csname cvhi@ext1.ext1|paired_diff_default|aware_tol9|f5tts|clean\endcsname{0.0}
\expandafter\def\csname cvd@ext1.ext1|paired_diff_default|aware_tol9|f5tts|clean\endcsname{298}
\expandafter\def\csname cv@ext1.ext1|paired_diff_default|aware|chatterbox|C0\endcsname{0.0}
\expandafter\def\csname cvlo@ext1.ext1|paired_diff_default|aware|chatterbox|C0\endcsname{0.0}
\expandafter\def\csname cvhi@ext1.ext1|paired_diff_default|aware|chatterbox|C0\endcsname{0.0}
\expandafter\def\csname cvd@ext1.ext1|paired_diff_default|aware|chatterbox|C0\endcsname{300}
\expandafter\def\csname cv@ext1.ext1|paired_diff_default|aware|chatterbox|C1b\endcsname{0.0}
\expandafter\def\csname cvlo@ext1.ext1|paired_diff_default|aware|chatterbox|C1b\endcsname{0.0}
\expandafter\def\csname cvhi@ext1.ext1|paired_diff_default|aware|chatterbox|C1b\endcsname{0.0}
\expandafter\def\csname cvd@ext1.ext1|paired_diff_default|aware|chatterbox|C1b\endcsname{300}
\expandafter\def\csname cv@ext1.ext1|paired_diff_default|aware|chatterbox|P1\endcsname{2.3}
\expandafter\def\csname cvlo@ext1.ext1|paired_diff_default|aware|chatterbox|P1\endcsname{-3.7}
\expandafter\def\csname cvhi@ext1.ext1|paired_diff_default|aware|chatterbox|P1\endcsname{8.1}
\expandafter\def\csname cvd@ext1.ext1|paired_diff_default|aware|chatterbox|P1\endcsname{300}
\expandafter\def\csname cv@ext1.ext1|paired_diff_default|aware|chatterbox|P1+A\endcsname{-1.3}
\expandafter\def\csname cvlo@ext1.ext1|paired_diff_default|aware|chatterbox|P1+A\endcsname{-7.8}
\expandafter\def\csname cvhi@ext1.ext1|paired_diff_default|aware|chatterbox|P1+A\endcsname{4.6}
\expandafter\def\csname cvd@ext1.ext1|paired_diff_default|aware|chatterbox|P1+A\endcsname{300}
\expandafter\def\csname cv@ext1.ext1|paired_diff_default|aware|chatterbox|P2\endcsname{3.7}
\expandafter\def\csname cvlo@ext1.ext1|paired_diff_default|aware|chatterbox|P2\endcsname{-3.0}
\expandafter\def\csname cvhi@ext1.ext1|paired_diff_default|aware|chatterbox|P2\endcsname{10.3}
\expandafter\def\csname cvd@ext1.ext1|paired_diff_default|aware|chatterbox|P2\endcsname{300}
\expandafter\def\csname cv@ext1.ext1|paired_diff_default|aware|chatterbox|P2+A\endcsname{0.7}
\expandafter\def\csname cvlo@ext1.ext1|paired_diff_default|aware|chatterbox|P2+A\endcsname{-6.7}
\expandafter\def\csname cvhi@ext1.ext1|paired_diff_default|aware|chatterbox|P2+A\endcsname{7.8}
\expandafter\def\csname cvd@ext1.ext1|paired_diff_default|aware|chatterbox|P2+A\endcsname{300}
\expandafter\def\csname cv@ext1.ext1|paired_diff_default|aware|chatterbox|P3\endcsname{-2.3}
\expandafter\def\csname cvlo@ext1.ext1|paired_diff_default|aware|chatterbox|P3\endcsname{-9.2}
\expandafter\def\csname cvhi@ext1.ext1|paired_diff_default|aware|chatterbox|P3\endcsname{5.1}
\expandafter\def\csname cvd@ext1.ext1|paired_diff_default|aware|chatterbox|P3\endcsname{300}
\expandafter\def\csname cv@ext1.ext1|paired_diff_default|aware|chatterbox|P3+A\endcsname{-7.0}
\expandafter\def\csname cvlo@ext1.ext1|paired_diff_default|aware|chatterbox|P3+A\endcsname{-14.3}
\expandafter\def\csname cvhi@ext1.ext1|paired_diff_default|aware|chatterbox|P3+A\endcsname{0.7}
\expandafter\def\csname cvd@ext1.ext1|paired_diff_default|aware|chatterbox|P3+A\endcsname{300}
\expandafter\def\csname cv@ext1.ext1|paired_diff_default|aware|chatterbox|P4a\endcsname{-6.3}
\expandafter\def\csname cvlo@ext1.ext1|paired_diff_default|aware|chatterbox|P4a\endcsname{-12.4}
\expandafter\def\csname cvhi@ext1.ext1|paired_diff_default|aware|chatterbox|P4a\endcsname{-0.3}
\expandafter\def\csname cvd@ext1.ext1|paired_diff_default|aware|chatterbox|P4a\endcsname{300}
\expandafter\def\csname cv@ext1.ext1|paired_diff_default|aware|chatterbox|P4a+A\endcsname{-9.0}
\expandafter\def\csname cvlo@ext1.ext1|paired_diff_default|aware|chatterbox|P4a+A\endcsname{-15.5}
\expandafter\def\csname cvhi@ext1.ext1|paired_diff_default|aware|chatterbox|P4a+A\endcsname{-2.3}
\expandafter\def\csname cvd@ext1.ext1|paired_diff_default|aware|chatterbox|P4a+A\endcsname{300}
\expandafter\def\csname cv@ext1.ext1|paired_diff_default|aware|chatterbox|clean\endcsname{0.0}
\expandafter\def\csname cvlo@ext1.ext1|paired_diff_default|aware|chatterbox|clean\endcsname{0.0}
\expandafter\def\csname cvhi@ext1.ext1|paired_diff_default|aware|chatterbox|clean\endcsname{0.0}
\expandafter\def\csname cvd@ext1.ext1|paired_diff_default|aware|chatterbox|clean\endcsname{300}
\expandafter\def\csname cv@ext1.ext1|paired_diff_default|aware|cosyvoice2|C0\endcsname{0.0}
\expandafter\def\csname cvlo@ext1.ext1|paired_diff_default|aware|cosyvoice2|C0\endcsname{0.0}
\expandafter\def\csname cvhi@ext1.ext1|paired_diff_default|aware|cosyvoice2|C0\endcsname{0.0}
\expandafter\def\csname cvd@ext1.ext1|paired_diff_default|aware|cosyvoice2|C0\endcsname{300}
\expandafter\def\csname cv@ext1.ext1|paired_diff_default|aware|cosyvoice2|C1b\endcsname{0.0}
\expandafter\def\csname cvlo@ext1.ext1|paired_diff_default|aware|cosyvoice2|C1b\endcsname{0.0}
\expandafter\def\csname cvhi@ext1.ext1|paired_diff_default|aware|cosyvoice2|C1b\endcsname{0.0}
\expandafter\def\csname cvd@ext1.ext1|paired_diff_default|aware|cosyvoice2|C1b\endcsname{300}
\expandafter\def\csname cv@ext1.ext1|paired_diff_default|aware|cosyvoice2|P1\endcsname{6.3}
\expandafter\def\csname cvlo@ext1.ext1|paired_diff_default|aware|cosyvoice2|P1\endcsname{0.7}
\expandafter\def\csname cvhi@ext1.ext1|paired_diff_default|aware|cosyvoice2|P1\endcsname{11.7}
\expandafter\def\csname cvd@ext1.ext1|paired_diff_default|aware|cosyvoice2|P1\endcsname{300}
\expandafter\def\csname cv@ext1.ext1|paired_diff_default|aware|cosyvoice2|P1+A\endcsname{2.3}
\expandafter\def\csname cvlo@ext1.ext1|paired_diff_default|aware|cosyvoice2|P1+A\endcsname{-3.4}
\expandafter\def\csname cvhi@ext1.ext1|paired_diff_default|aware|cosyvoice2|P1+A\endcsname{7.7}
\expandafter\def\csname cvd@ext1.ext1|paired_diff_default|aware|cosyvoice2|P1+A\endcsname{300}
\expandafter\def\csname cv@ext1.ext1|paired_diff_default|aware|cosyvoice2|P2\endcsname{4.3}
\expandafter\def\csname cvlo@ext1.ext1|paired_diff_default|aware|cosyvoice2|P2\endcsname{-2.7}
\expandafter\def\csname cvhi@ext1.ext1|paired_diff_default|aware|cosyvoice2|P2\endcsname{11.1}
\expandafter\def\csname cvd@ext1.ext1|paired_diff_default|aware|cosyvoice2|P2\endcsname{300}
\expandafter\def\csname cv@ext1.ext1|paired_diff_default|aware|cosyvoice2|P2+A\endcsname{7.3}
\expandafter\def\csname cvlo@ext1.ext1|paired_diff_default|aware|cosyvoice2|P2+A\endcsname{-0.3}
\expandafter\def\csname cvhi@ext1.ext1|paired_diff_default|aware|cosyvoice2|P2+A\endcsname{15.0}
\expandafter\def\csname cvd@ext1.ext1|paired_diff_default|aware|cosyvoice2|P2+A\endcsname{300}
\expandafter\def\csname cv@ext1.ext1|paired_diff_default|aware|cosyvoice2|P3\endcsname{-5.3}
\expandafter\def\csname cvlo@ext1.ext1|paired_diff_default|aware|cosyvoice2|P3\endcsname{-13.7}
\expandafter\def\csname cvhi@ext1.ext1|paired_diff_default|aware|cosyvoice2|P3\endcsname{3.0}
\expandafter\def\csname cvd@ext1.ext1|paired_diff_default|aware|cosyvoice2|P3\endcsname{300}
\expandafter\def\csname cv@ext1.ext1|paired_diff_default|aware|cosyvoice2|P3+A\endcsname{-2.0}
\expandafter\def\csname cvlo@ext1.ext1|paired_diff_default|aware|cosyvoice2|P3+A\endcsname{-10.2}
\expandafter\def\csname cvhi@ext1.ext1|paired_diff_default|aware|cosyvoice2|P3+A\endcsname{6.4}
\expandafter\def\csname cvd@ext1.ext1|paired_diff_default|aware|cosyvoice2|P3+A\endcsname{300}
\expandafter\def\csname cv@ext1.ext1|paired_diff_default|aware|cosyvoice2|P4a\endcsname{-6.7}
\expandafter\def\csname cvlo@ext1.ext1|paired_diff_default|aware|cosyvoice2|P4a\endcsname{-13.4}
\expandafter\def\csname cvhi@ext1.ext1|paired_diff_default|aware|cosyvoice2|P4a\endcsname{0.0}
\expandafter\def\csname cvd@ext1.ext1|paired_diff_default|aware|cosyvoice2|P4a\endcsname{300}
\expandafter\def\csname cv@ext1.ext1|paired_diff_default|aware|cosyvoice2|P4a+A\endcsname{-7.7}
\expandafter\def\csname cvlo@ext1.ext1|paired_diff_default|aware|cosyvoice2|P4a+A\endcsname{-15.2}
\expandafter\def\csname cvhi@ext1.ext1|paired_diff_default|aware|cosyvoice2|P4a+A\endcsname{0.0}
\expandafter\def\csname cvd@ext1.ext1|paired_diff_default|aware|cosyvoice2|P4a+A\endcsname{300}
\expandafter\def\csname cv@ext1.ext1|paired_diff_default|aware|cosyvoice2|clean\endcsname{0.0}
\expandafter\def\csname cvlo@ext1.ext1|paired_diff_default|aware|cosyvoice2|clean\endcsname{0.0}
\expandafter\def\csname cvhi@ext1.ext1|paired_diff_default|aware|cosyvoice2|clean\endcsname{0.0}
\expandafter\def\csname cvd@ext1.ext1|paired_diff_default|aware|cosyvoice2|clean\endcsname{300}
\expandafter\def\csname cv@ext1.ext1|paired_diff_default|aware|f5tts|C0\endcsname{0.0}
\expandafter\def\csname cvlo@ext1.ext1|paired_diff_default|aware|f5tts|C0\endcsname{0.0}
\expandafter\def\csname cvhi@ext1.ext1|paired_diff_default|aware|f5tts|C0\endcsname{0.0}
\expandafter\def\csname cvd@ext1.ext1|paired_diff_default|aware|f5tts|C0\endcsname{298}
\expandafter\def\csname cv@ext1.ext1|paired_diff_default|aware|f5tts|C1b\endcsname{0.0}
\expandafter\def\csname cvlo@ext1.ext1|paired_diff_default|aware|f5tts|C1b\endcsname{0.0}
\expandafter\def\csname cvhi@ext1.ext1|paired_diff_default|aware|f5tts|C1b\endcsname{0.0}
\expandafter\def\csname cvd@ext1.ext1|paired_diff_default|aware|f5tts|C1b\endcsname{298}
\expandafter\def\csname cv@ext1.ext1|paired_diff_default|aware|f5tts|P1\endcsname{2.0}
\expandafter\def\csname cvlo@ext1.ext1|paired_diff_default|aware|f5tts|P1\endcsname{-3.7}
\expandafter\def\csname cvhi@ext1.ext1|paired_diff_default|aware|f5tts|P1\endcsname{7.7}
\expandafter\def\csname cvd@ext1.ext1|paired_diff_default|aware|f5tts|P1\endcsname{298}
\expandafter\def\csname cv@ext1.ext1|paired_diff_default|aware|f5tts|P1+A\endcsname{-9.1}
\expandafter\def\csname cvlo@ext1.ext1|paired_diff_default|aware|f5tts|P1+A\endcsname{-14.8}
\expandafter\def\csname cvhi@ext1.ext1|paired_diff_default|aware|f5tts|P1+A\endcsname{-3.4}
\expandafter\def\csname cvd@ext1.ext1|paired_diff_default|aware|f5tts|P1+A\endcsname{298}
\expandafter\def\csname cv@ext1.ext1|paired_diff_default|aware|f5tts|P2\endcsname{0.0}
\expandafter\def\csname cvlo@ext1.ext1|paired_diff_default|aware|f5tts|P2\endcsname{-7.5}
\expandafter\def\csname cvhi@ext1.ext1|paired_diff_default|aware|f5tts|P2\endcsname{7.1}
\expandafter\def\csname cvd@ext1.ext1|paired_diff_default|aware|f5tts|P2\endcsname{298}
\expandafter\def\csname cv@ext1.ext1|paired_diff_default|aware|f5tts|P2+A\endcsname{-7.4}
\expandafter\def\csname cvlo@ext1.ext1|paired_diff_default|aware|f5tts|P2+A\endcsname{-14.8}
\expandafter\def\csname cvhi@ext1.ext1|paired_diff_default|aware|f5tts|P2+A\endcsname{-0.3}
\expandafter\def\csname cvd@ext1.ext1|paired_diff_default|aware|f5tts|P2+A\endcsname{298}
\expandafter\def\csname cv@ext1.ext1|paired_diff_default|aware|f5tts|P3\endcsname{-11.1}
\expandafter\def\csname cvlo@ext1.ext1|paired_diff_default|aware|f5tts|P3\endcsname{-19.1}
\expandafter\def\csname cvhi@ext1.ext1|paired_diff_default|aware|f5tts|P3\endcsname{-3.0}
\expandafter\def\csname cvd@ext1.ext1|paired_diff_default|aware|f5tts|P3\endcsname{298}
\expandafter\def\csname cv@ext1.ext1|paired_diff_default|aware|f5tts|P3+A\endcsname{-14.8}
\expandafter\def\csname cvlo@ext1.ext1|paired_diff_default|aware|f5tts|P3+A\endcsname{-22.5}
\expandafter\def\csname cvhi@ext1.ext1|paired_diff_default|aware|f5tts|P3+A\endcsname{-6.5}
\expandafter\def\csname cvd@ext1.ext1|paired_diff_default|aware|f5tts|P3+A\endcsname{298}
\expandafter\def\csname cv@ext1.ext1|paired_diff_default|aware|f5tts|P4a\endcsname{-9.4}
\expandafter\def\csname cvlo@ext1.ext1|paired_diff_default|aware|f5tts|P4a\endcsname{-15.4}
\expandafter\def\csname cvhi@ext1.ext1|paired_diff_default|aware|f5tts|P4a\endcsname{-3.0}
\expandafter\def\csname cvd@ext1.ext1|paired_diff_default|aware|f5tts|P4a\endcsname{298}
\expandafter\def\csname cv@ext1.ext1|paired_diff_default|aware|f5tts|P4a+A\endcsname{-12.1}
\expandafter\def\csname cvlo@ext1.ext1|paired_diff_default|aware|f5tts|P4a+A\endcsname{-18.8}
\expandafter\def\csname cvhi@ext1.ext1|paired_diff_default|aware|f5tts|P4a+A\endcsname{-5.3}
\expandafter\def\csname cvd@ext1.ext1|paired_diff_default|aware|f5tts|P4a+A\endcsname{298}
\expandafter\def\csname cv@ext1.ext1|paired_diff_default|aware|f5tts|clean\endcsname{0.0}
\expandafter\def\csname cvlo@ext1.ext1|paired_diff_default|aware|f5tts|clean\endcsname{0.0}
\expandafter\def\csname cvhi@ext1.ext1|paired_diff_default|aware|f5tts|clean\endcsname{0.0}
\expandafter\def\csname cvd@ext1.ext1|paired_diff_default|aware|f5tts|clean\endcsname{298}
\expandafter\def\csname cv@ext1.ext1|paired_diff_default|craw|chatterbox|C0\endcsname{0.0}
\expandafter\def\csname cvlo@ext1.ext1|paired_diff_default|craw|chatterbox|C0\endcsname{0.0}
\expandafter\def\csname cvhi@ext1.ext1|paired_diff_default|craw|chatterbox|C0\endcsname{0.0}
\expandafter\def\csname cvd@ext1.ext1|paired_diff_default|craw|chatterbox|C0\endcsname{300}
\expandafter\def\csname cv@ext1.ext1|paired_diff_default|craw|chatterbox|C1b\endcsname{0.0}
\expandafter\def\csname cvlo@ext1.ext1|paired_diff_default|craw|chatterbox|C1b\endcsname{0.0}
\expandafter\def\csname cvhi@ext1.ext1|paired_diff_default|craw|chatterbox|C1b\endcsname{0.0}
\expandafter\def\csname cvd@ext1.ext1|paired_diff_default|craw|chatterbox|C1b\endcsname{300}
\expandafter\def\csname cv@ext1.ext1|paired_diff_default|craw|chatterbox|P1\endcsname{0.0}
\expandafter\def\csname cvlo@ext1.ext1|paired_diff_default|craw|chatterbox|P1\endcsname{0.0}
\expandafter\def\csname cvhi@ext1.ext1|paired_diff_default|craw|chatterbox|P1\endcsname{0.0}
\expandafter\def\csname cvd@ext1.ext1|paired_diff_default|craw|chatterbox|P1\endcsname{300}
\expandafter\def\csname cv@ext1.ext1|paired_diff_default|craw|chatterbox|P1+A\endcsname{0.0}
\expandafter\def\csname cvlo@ext1.ext1|paired_diff_default|craw|chatterbox|P1+A\endcsname{0.0}
\expandafter\def\csname cvhi@ext1.ext1|paired_diff_default|craw|chatterbox|P1+A\endcsname{0.0}
\expandafter\def\csname cvd@ext1.ext1|paired_diff_default|craw|chatterbox|P1+A\endcsname{300}
\expandafter\def\csname cv@ext1.ext1|paired_diff_default|craw|chatterbox|P2\endcsname{0.0}
\expandafter\def\csname cvlo@ext1.ext1|paired_diff_default|craw|chatterbox|P2\endcsname{0.0}
\expandafter\def\csname cvhi@ext1.ext1|paired_diff_default|craw|chatterbox|P2\endcsname{0.0}
\expandafter\def\csname cvd@ext1.ext1|paired_diff_default|craw|chatterbox|P2\endcsname{300}
\expandafter\def\csname cv@ext1.ext1|paired_diff_default|craw|chatterbox|P2+A\endcsname{0.0}
\expandafter\def\csname cvlo@ext1.ext1|paired_diff_default|craw|chatterbox|P2+A\endcsname{0.0}
\expandafter\def\csname cvhi@ext1.ext1|paired_diff_default|craw|chatterbox|P2+A\endcsname{0.0}
\expandafter\def\csname cvd@ext1.ext1|paired_diff_default|craw|chatterbox|P2+A\endcsname{300}
\expandafter\def\csname cv@ext1.ext1|paired_diff_default|craw|chatterbox|P3\endcsname{0.7}
\expandafter\def\csname cvlo@ext1.ext1|paired_diff_default|craw|chatterbox|P3\endcsname{0.0}
\expandafter\def\csname cvhi@ext1.ext1|paired_diff_default|craw|chatterbox|P3\endcsname{1.7}
\expandafter\def\csname cvd@ext1.ext1|paired_diff_default|craw|chatterbox|P3\endcsname{300}
\expandafter\def\csname cv@ext1.ext1|paired_diff_default|craw|chatterbox|P3+A\endcsname{0.0}
\expandafter\def\csname cvlo@ext1.ext1|paired_diff_default|craw|chatterbox|P3+A\endcsname{-1.0}
\expandafter\def\csname cvhi@ext1.ext1|paired_diff_default|craw|chatterbox|P3+A\endcsname{1.0}
\expandafter\def\csname cvd@ext1.ext1|paired_diff_default|craw|chatterbox|P3+A\endcsname{300}
\expandafter\def\csname cv@ext1.ext1|paired_diff_default|craw|chatterbox|P4a\endcsname{1.7}
\expandafter\def\csname cvlo@ext1.ext1|paired_diff_default|craw|chatterbox|P4a\endcsname{0.0}
\expandafter\def\csname cvhi@ext1.ext1|paired_diff_default|craw|chatterbox|P4a\endcsname{3.4}
\expandafter\def\csname cvd@ext1.ext1|paired_diff_default|craw|chatterbox|P4a\endcsname{300}
\expandafter\def\csname cv@ext1.ext1|paired_diff_default|craw|chatterbox|P4a+A\endcsname{-0.7}
\expandafter\def\csname cvlo@ext1.ext1|paired_diff_default|craw|chatterbox|P4a+A\endcsname{-2.7}
\expandafter\def\csname cvhi@ext1.ext1|paired_diff_default|craw|chatterbox|P4a+A\endcsname{1.0}
\expandafter\def\csname cvd@ext1.ext1|paired_diff_default|craw|chatterbox|P4a+A\endcsname{300}
\expandafter\def\csname cv@ext1.ext1|paired_diff_default|craw|chatterbox|clean\endcsname{0.0}
\expandafter\def\csname cvlo@ext1.ext1|paired_diff_default|craw|chatterbox|clean\endcsname{0.0}
\expandafter\def\csname cvhi@ext1.ext1|paired_diff_default|craw|chatterbox|clean\endcsname{0.0}
\expandafter\def\csname cvd@ext1.ext1|paired_diff_default|craw|chatterbox|clean\endcsname{300}
\expandafter\def\csname cv@ext1.ext1|paired_diff_default|craw|cosyvoice2|C0\endcsname{0.0}
\expandafter\def\csname cvlo@ext1.ext1|paired_diff_default|craw|cosyvoice2|C0\endcsname{0.0}
\expandafter\def\csname cvhi@ext1.ext1|paired_diff_default|craw|cosyvoice2|C0\endcsname{0.0}
\expandafter\def\csname cvd@ext1.ext1|paired_diff_default|craw|cosyvoice2|C0\endcsname{300}
\expandafter\def\csname cv@ext1.ext1|paired_diff_default|craw|cosyvoice2|C1b\endcsname{0.0}
\expandafter\def\csname cvlo@ext1.ext1|paired_diff_default|craw|cosyvoice2|C1b\endcsname{0.0}
\expandafter\def\csname cvhi@ext1.ext1|paired_diff_default|craw|cosyvoice2|C1b\endcsname{0.0}
\expandafter\def\csname cvd@ext1.ext1|paired_diff_default|craw|cosyvoice2|C1b\endcsname{300}
\expandafter\def\csname cv@ext1.ext1|paired_diff_default|craw|cosyvoice2|P1\endcsname{0.0}
\expandafter\def\csname cvlo@ext1.ext1|paired_diff_default|craw|cosyvoice2|P1\endcsname{0.0}
\expandafter\def\csname cvhi@ext1.ext1|paired_diff_default|craw|cosyvoice2|P1\endcsname{0.0}
\expandafter\def\csname cvd@ext1.ext1|paired_diff_default|craw|cosyvoice2|P1\endcsname{300}
\expandafter\def\csname cv@ext1.ext1|paired_diff_default|craw|cosyvoice2|P1+A\endcsname{0.0}
\expandafter\def\csname cvlo@ext1.ext1|paired_diff_default|craw|cosyvoice2|P1+A\endcsname{0.0}
\expandafter\def\csname cvhi@ext1.ext1|paired_diff_default|craw|cosyvoice2|P1+A\endcsname{0.0}
\expandafter\def\csname cvd@ext1.ext1|paired_diff_default|craw|cosyvoice2|P1+A\endcsname{300}
\expandafter\def\csname cv@ext1.ext1|paired_diff_default|craw|cosyvoice2|P2\endcsname{0.0}
\expandafter\def\csname cvlo@ext1.ext1|paired_diff_default|craw|cosyvoice2|P2\endcsname{0.0}
\expandafter\def\csname cvhi@ext1.ext1|paired_diff_default|craw|cosyvoice2|P2\endcsname{0.0}
\expandafter\def\csname cvd@ext1.ext1|paired_diff_default|craw|cosyvoice2|P2\endcsname{300}
\expandafter\def\csname cv@ext1.ext1|paired_diff_default|craw|cosyvoice2|P2+A\endcsname{0.0}
\expandafter\def\csname cvlo@ext1.ext1|paired_diff_default|craw|cosyvoice2|P2+A\endcsname{0.0}
\expandafter\def\csname cvhi@ext1.ext1|paired_diff_default|craw|cosyvoice2|P2+A\endcsname{0.0}
\expandafter\def\csname cvd@ext1.ext1|paired_diff_default|craw|cosyvoice2|P2+A\endcsname{300}
\expandafter\def\csname cv@ext1.ext1|paired_diff_default|craw|cosyvoice2|P3\endcsname{0.7}
\expandafter\def\csname cvlo@ext1.ext1|paired_diff_default|craw|cosyvoice2|P3\endcsname{0.0}
\expandafter\def\csname cvhi@ext1.ext1|paired_diff_default|craw|cosyvoice2|P3\endcsname{1.7}
\expandafter\def\csname cvd@ext1.ext1|paired_diff_default|craw|cosyvoice2|P3\endcsname{300}
\expandafter\def\csname cv@ext1.ext1|paired_diff_default|craw|cosyvoice2|P3+A\endcsname{0.3}
\expandafter\def\csname cvlo@ext1.ext1|paired_diff_default|craw|cosyvoice2|P3+A\endcsname{0.0}
\expandafter\def\csname cvhi@ext1.ext1|paired_diff_default|craw|cosyvoice2|P3+A\endcsname{1.0}
\expandafter\def\csname cvd@ext1.ext1|paired_diff_default|craw|cosyvoice2|P3+A\endcsname{300}
\expandafter\def\csname cv@ext1.ext1|paired_diff_default|craw|cosyvoice2|P4a\endcsname{1.0}
\expandafter\def\csname cvlo@ext1.ext1|paired_diff_default|craw|cosyvoice2|P4a\endcsname{-1.0}
\expandafter\def\csname cvhi@ext1.ext1|paired_diff_default|craw|cosyvoice2|P4a\endcsname{3.0}
\expandafter\def\csname cvd@ext1.ext1|paired_diff_default|craw|cosyvoice2|P4a\endcsname{300}
\expandafter\def\csname cv@ext1.ext1|paired_diff_default|craw|cosyvoice2|P4a+A\endcsname{0.0}
\expandafter\def\csname cvlo@ext1.ext1|paired_diff_default|craw|cosyvoice2|P4a+A\endcsname{-1.7}
\expandafter\def\csname cvhi@ext1.ext1|paired_diff_default|craw|cosyvoice2|P4a+A\endcsname{1.7}
\expandafter\def\csname cvd@ext1.ext1|paired_diff_default|craw|cosyvoice2|P4a+A\endcsname{300}
\expandafter\def\csname cv@ext1.ext1|paired_diff_default|craw|cosyvoice2|clean\endcsname{0.0}
\expandafter\def\csname cvlo@ext1.ext1|paired_diff_default|craw|cosyvoice2|clean\endcsname{0.0}
\expandafter\def\csname cvhi@ext1.ext1|paired_diff_default|craw|cosyvoice2|clean\endcsname{0.0}
\expandafter\def\csname cvd@ext1.ext1|paired_diff_default|craw|cosyvoice2|clean\endcsname{300}
\expandafter\def\csname cv@ext1.ext1|paired_diff_default|craw|f5tts|C0\endcsname{0.0}
\expandafter\def\csname cvlo@ext1.ext1|paired_diff_default|craw|f5tts|C0\endcsname{0.0}
\expandafter\def\csname cvhi@ext1.ext1|paired_diff_default|craw|f5tts|C0\endcsname{0.0}
\expandafter\def\csname cvd@ext1.ext1|paired_diff_default|craw|f5tts|C0\endcsname{298}
\expandafter\def\csname cv@ext1.ext1|paired_diff_default|craw|f5tts|C1b\endcsname{-0.3}
\expandafter\def\csname cvlo@ext1.ext1|paired_diff_default|craw|f5tts|C1b\endcsname{-1.0}
\expandafter\def\csname cvhi@ext1.ext1|paired_diff_default|craw|f5tts|C1b\endcsname{0.0}
\expandafter\def\csname cvd@ext1.ext1|paired_diff_default|craw|f5tts|C1b\endcsname{298}
\expandafter\def\csname cv@ext1.ext1|paired_diff_default|craw|f5tts|P1\endcsname{-0.3}
\expandafter\def\csname cvlo@ext1.ext1|paired_diff_default|craw|f5tts|P1\endcsname{-1.0}
\expandafter\def\csname cvhi@ext1.ext1|paired_diff_default|craw|f5tts|P1\endcsname{0.0}
\expandafter\def\csname cvd@ext1.ext1|paired_diff_default|craw|f5tts|P1\endcsname{298}
\expandafter\def\csname cv@ext1.ext1|paired_diff_default|craw|f5tts|P1+A\endcsname{0.0}
\expandafter\def\csname cvlo@ext1.ext1|paired_diff_default|craw|f5tts|P1+A\endcsname{0.0}
\expandafter\def\csname cvhi@ext1.ext1|paired_diff_default|craw|f5tts|P1+A\endcsname{0.0}
\expandafter\def\csname cvd@ext1.ext1|paired_diff_default|craw|f5tts|P1+A\endcsname{298}
\expandafter\def\csname cv@ext1.ext1|paired_diff_default|craw|f5tts|P2\endcsname{0.0}
\expandafter\def\csname cvlo@ext1.ext1|paired_diff_default|craw|f5tts|P2\endcsname{0.0}
\expandafter\def\csname cvhi@ext1.ext1|paired_diff_default|craw|f5tts|P2\endcsname{0.0}
\expandafter\def\csname cvd@ext1.ext1|paired_diff_default|craw|f5tts|P2\endcsname{298}
\expandafter\def\csname cv@ext1.ext1|paired_diff_default|craw|f5tts|P2+A\endcsname{-0.3}
\expandafter\def\csname cvlo@ext1.ext1|paired_diff_default|craw|f5tts|P2+A\endcsname{-1.0}
\expandafter\def\csname cvhi@ext1.ext1|paired_diff_default|craw|f5tts|P2+A\endcsname{0.0}
\expandafter\def\csname cvd@ext1.ext1|paired_diff_default|craw|f5tts|P2+A\endcsname{298}
\expandafter\def\csname cv@ext1.ext1|paired_diff_default|craw|f5tts|P3\endcsname{0.3}
\expandafter\def\csname cvlo@ext1.ext1|paired_diff_default|craw|f5tts|P3\endcsname{-0.7}
\expandafter\def\csname cvhi@ext1.ext1|paired_diff_default|craw|f5tts|P3\endcsname{1.7}
\expandafter\def\csname cvd@ext1.ext1|paired_diff_default|craw|f5tts|P3\endcsname{298}
\expandafter\def\csname cv@ext1.ext1|paired_diff_default|craw|f5tts|P3+A\endcsname{-1.3}
\expandafter\def\csname cvlo@ext1.ext1|paired_diff_default|craw|f5tts|P3+A\endcsname{-3.4}
\expandafter\def\csname cvhi@ext1.ext1|paired_diff_default|craw|f5tts|P3+A\endcsname{0.3}
\expandafter\def\csname cvd@ext1.ext1|paired_diff_default|craw|f5tts|P3+A\endcsname{298}
\expandafter\def\csname cv@ext1.ext1|paired_diff_default|craw|f5tts|P4a\endcsname{-1.0}
\expandafter\def\csname cvlo@ext1.ext1|paired_diff_default|craw|f5tts|P4a\endcsname{-3.7}
\expandafter\def\csname cvhi@ext1.ext1|paired_diff_default|craw|f5tts|P4a\endcsname{1.6}
\expandafter\def\csname cvd@ext1.ext1|paired_diff_default|craw|f5tts|P4a\endcsname{298}
\expandafter\def\csname cv@ext1.ext1|paired_diff_default|craw|f5tts|P4a+A\endcsname{-3.0}
\expandafter\def\csname cvlo@ext1.ext1|paired_diff_default|craw|f5tts|P4a+A\endcsname{-6.0}
\expandafter\def\csname cvhi@ext1.ext1|paired_diff_default|craw|f5tts|P4a+A\endcsname{-0.3}
\expandafter\def\csname cvd@ext1.ext1|paired_diff_default|craw|f5tts|P4a+A\endcsname{298}
\expandafter\def\csname cv@ext1.ext1|paired_diff_default|craw|f5tts|clean\endcsname{0.0}
\expandafter\def\csname cvlo@ext1.ext1|paired_diff_default|craw|f5tts|clean\endcsname{0.0}
\expandafter\def\csname cvhi@ext1.ext1|paired_diff_default|craw|f5tts|clean\endcsname{0.0}
\expandafter\def\csname cvd@ext1.ext1|paired_diff_default|craw|f5tts|clean\endcsname{298}
\expandafter\def\csname cv@ext1.ext1|paired_diff_default|perth|chatterbox|C0\endcsname{0.3}
\expandafter\def\csname cvlo@ext1.ext1|paired_diff_default|perth|chatterbox|C0\endcsname{0.0}
\expandafter\def\csname cvhi@ext1.ext1|paired_diff_default|perth|chatterbox|C0\endcsname{1.0}
\expandafter\def\csname cvd@ext1.ext1|paired_diff_default|perth|chatterbox|C0\endcsname{300}
\expandafter\def\csname cv@ext1.ext1|paired_diff_default|perth|chatterbox|C1b\endcsname{0.3}
\expandafter\def\csname cvlo@ext1.ext1|paired_diff_default|perth|chatterbox|C1b\endcsname{0.0}
\expandafter\def\csname cvhi@ext1.ext1|paired_diff_default|perth|chatterbox|C1b\endcsname{1.0}
\expandafter\def\csname cvd@ext1.ext1|paired_diff_default|perth|chatterbox|C1b\endcsname{300}
\expandafter\def\csname cv@ext1.ext1|paired_diff_default|perth|chatterbox|P1\endcsname{4.7}
\expandafter\def\csname cvlo@ext1.ext1|paired_diff_default|perth|chatterbox|P1\endcsname{2.0}
\expandafter\def\csname cvhi@ext1.ext1|paired_diff_default|perth|chatterbox|P1\endcsname{7.6}
\expandafter\def\csname cvd@ext1.ext1|paired_diff_default|perth|chatterbox|P1\endcsname{300}
\expandafter\def\csname cv@ext1.ext1|paired_diff_default|perth|chatterbox|P1+A\endcsname{9.7}
\expandafter\def\csname cvlo@ext1.ext1|paired_diff_default|perth|chatterbox|P1+A\endcsname{4.3}
\expandafter\def\csname cvhi@ext1.ext1|paired_diff_default|perth|chatterbox|P1+A\endcsname{15.6}
\expandafter\def\csname cvd@ext1.ext1|paired_diff_default|perth|chatterbox|P1+A\endcsname{300}
\expandafter\def\csname cv@ext1.ext1|paired_diff_default|perth|chatterbox|P2\endcsname{1.7}
\expandafter\def\csname cvlo@ext1.ext1|paired_diff_default|perth|chatterbox|P2\endcsname{-2.0}
\expandafter\def\csname cvhi@ext1.ext1|paired_diff_default|perth|chatterbox|P2\endcsname{5.7}
\expandafter\def\csname cvd@ext1.ext1|paired_diff_default|perth|chatterbox|P2\endcsname{300}
\expandafter\def\csname cv@ext1.ext1|paired_diff_default|perth|chatterbox|P2+A\endcsname{-6.7}
\expandafter\def\csname cvlo@ext1.ext1|paired_diff_default|perth|chatterbox|P2+A\endcsname{-15.9}
\expandafter\def\csname cvhi@ext1.ext1|paired_diff_default|perth|chatterbox|P2+A\endcsname{2.3}
\expandafter\def\csname cvd@ext1.ext1|paired_diff_default|perth|chatterbox|P2+A\endcsname{300}
\expandafter\def\csname cv@ext1.ext1|paired_diff_default|perth|chatterbox|P3\endcsname{8.3}
\expandafter\def\csname cvlo@ext1.ext1|paired_diff_default|perth|chatterbox|P3\endcsname{1.3}
\expandafter\def\csname cvhi@ext1.ext1|paired_diff_default|perth|chatterbox|P3\endcsname{16.1}
\expandafter\def\csname cvd@ext1.ext1|paired_diff_default|perth|chatterbox|P3\endcsname{300}
\expandafter\def\csname cv@ext1.ext1|paired_diff_default|perth|chatterbox|P3+A\endcsname{2.0}
\expandafter\def\csname cvlo@ext1.ext1|paired_diff_default|perth|chatterbox|P3+A\endcsname{-7.9}
\expandafter\def\csname cvhi@ext1.ext1|paired_diff_default|perth|chatterbox|P3+A\endcsname{11.9}
\expandafter\def\csname cvd@ext1.ext1|paired_diff_default|perth|chatterbox|P3+A\endcsname{300}
\expandafter\def\csname cv@ext1.ext1|paired_diff_default|perth|chatterbox|P4a\endcsname{-15.7}
\expandafter\def\csname cvlo@ext1.ext1|paired_diff_default|perth|chatterbox|P4a\endcsname{-25.8}
\expandafter\def\csname cvhi@ext1.ext1|paired_diff_default|perth|chatterbox|P4a\endcsname{-5.4}
\expandafter\def\csname cvd@ext1.ext1|paired_diff_default|perth|chatterbox|P4a\endcsname{300}
\expandafter\def\csname cv@ext1.ext1|paired_diff_default|perth|chatterbox|P4a+A\endcsname{-8.0}
\expandafter\def\csname cvlo@ext1.ext1|paired_diff_default|perth|chatterbox|P4a+A\endcsname{-13.5}
\expandafter\def\csname cvhi@ext1.ext1|paired_diff_default|perth|chatterbox|P4a+A\endcsname{-2.3}
\expandafter\def\csname cvd@ext1.ext1|paired_diff_default|perth|chatterbox|P4a+A\endcsname{300}
\expandafter\def\csname cv@ext1.ext1|paired_diff_default|perth|chatterbox|clean\endcsname{0.3}
\expandafter\def\csname cvlo@ext1.ext1|paired_diff_default|perth|chatterbox|clean\endcsname{0.0}
\expandafter\def\csname cvhi@ext1.ext1|paired_diff_default|perth|chatterbox|clean\endcsname{1.0}
\expandafter\def\csname cvd@ext1.ext1|paired_diff_default|perth|chatterbox|clean\endcsname{300}
\expandafter\def\csname cv@ext1.ext1|paired_diff_default|perth|cosyvoice2|C0\endcsname{0.3}
\expandafter\def\csname cvlo@ext1.ext1|paired_diff_default|perth|cosyvoice2|C0\endcsname{0.0}
\expandafter\def\csname cvhi@ext1.ext1|paired_diff_default|perth|cosyvoice2|C0\endcsname{1.0}
\expandafter\def\csname cvd@ext1.ext1|paired_diff_default|perth|cosyvoice2|C0\endcsname{300}
\expandafter\def\csname cv@ext1.ext1|paired_diff_default|perth|cosyvoice2|C1b\endcsname{0.3}
\expandafter\def\csname cvlo@ext1.ext1|paired_diff_default|perth|cosyvoice2|C1b\endcsname{0.0}
\expandafter\def\csname cvhi@ext1.ext1|paired_diff_default|perth|cosyvoice2|C1b\endcsname{1.0}
\expandafter\def\csname cvd@ext1.ext1|paired_diff_default|perth|cosyvoice2|C1b\endcsname{300}
\expandafter\def\csname cv@ext1.ext1|paired_diff_default|perth|cosyvoice2|P1\endcsname{4.7}
\expandafter\def\csname cvlo@ext1.ext1|paired_diff_default|perth|cosyvoice2|P1\endcsname{2.0}
\expandafter\def\csname cvhi@ext1.ext1|paired_diff_default|perth|cosyvoice2|P1\endcsname{7.6}
\expandafter\def\csname cvd@ext1.ext1|paired_diff_default|perth|cosyvoice2|P1\endcsname{300}
\expandafter\def\csname cv@ext1.ext1|paired_diff_default|perth|cosyvoice2|P1+A\endcsname{7.7}
\expandafter\def\csname cvlo@ext1.ext1|paired_diff_default|perth|cosyvoice2|P1+A\endcsname{2.0}
\expandafter\def\csname cvhi@ext1.ext1|paired_diff_default|perth|cosyvoice2|P1+A\endcsname{13.9}
\expandafter\def\csname cvd@ext1.ext1|paired_diff_default|perth|cosyvoice2|P1+A\endcsname{300}
\expandafter\def\csname cv@ext1.ext1|paired_diff_default|perth|cosyvoice2|P2\endcsname{4.0}
\expandafter\def\csname cvlo@ext1.ext1|paired_diff_default|perth|cosyvoice2|P2\endcsname{0.0}
\expandafter\def\csname cvhi@ext1.ext1|paired_diff_default|perth|cosyvoice2|P2\endcsname{8.1}
\expandafter\def\csname cvd@ext1.ext1|paired_diff_default|perth|cosyvoice2|P2\endcsname{300}
\expandafter\def\csname cv@ext1.ext1|paired_diff_default|perth|cosyvoice2|P2+A\endcsname{3.3}
\expandafter\def\csname cvlo@ext1.ext1|paired_diff_default|perth|cosyvoice2|P2+A\endcsname{-5.3}
\expandafter\def\csname cvhi@ext1.ext1|paired_diff_default|perth|cosyvoice2|P2+A\endcsname{12.4}
\expandafter\def\csname cvd@ext1.ext1|paired_diff_default|perth|cosyvoice2|P2+A\endcsname{300}
\expandafter\def\csname cv@ext1.ext1|paired_diff_default|perth|cosyvoice2|P3\endcsname{3.3}
\expandafter\def\csname cvlo@ext1.ext1|paired_diff_default|perth|cosyvoice2|P3\endcsname{-4.3}
\expandafter\def\csname cvhi@ext1.ext1|paired_diff_default|perth|cosyvoice2|P3\endcsname{11.1}
\expandafter\def\csname cvd@ext1.ext1|paired_diff_default|perth|cosyvoice2|P3\endcsname{300}
\expandafter\def\csname cv@ext1.ext1|paired_diff_default|perth|cosyvoice2|P3+A\endcsname{-1.0}
\expandafter\def\csname cvlo@ext1.ext1|paired_diff_default|perth|cosyvoice2|P3+A\endcsname{-11.9}
\expandafter\def\csname cvhi@ext1.ext1|paired_diff_default|perth|cosyvoice2|P3+A\endcsname{9.7}
\expandafter\def\csname cvd@ext1.ext1|paired_diff_default|perth|cosyvoice2|P3+A\endcsname{300}
\expandafter\def\csname cv@ext1.ext1|paired_diff_default|perth|cosyvoice2|P4a\endcsname{-27.3}
\expandafter\def\csname cvlo@ext1.ext1|paired_diff_default|perth|cosyvoice2|P4a\endcsname{-35.3}
\expandafter\def\csname cvhi@ext1.ext1|paired_diff_default|perth|cosyvoice2|P4a\endcsname{-19.1}
\expandafter\def\csname cvd@ext1.ext1|paired_diff_default|perth|cosyvoice2|P4a\endcsname{300}
\expandafter\def\csname cv@ext1.ext1|paired_diff_default|perth|cosyvoice2|P4a+A\endcsname{-8.7}
\expandafter\def\csname cvlo@ext1.ext1|paired_diff_default|perth|cosyvoice2|P4a+A\endcsname{-14.7}
\expandafter\def\csname cvhi@ext1.ext1|paired_diff_default|perth|cosyvoice2|P4a+A\endcsname{-2.4}
\expandafter\def\csname cvd@ext1.ext1|paired_diff_default|perth|cosyvoice2|P4a+A\endcsname{300}
\expandafter\def\csname cv@ext1.ext1|paired_diff_default|perth|cosyvoice2|clean\endcsname{0.3}
\expandafter\def\csname cvlo@ext1.ext1|paired_diff_default|perth|cosyvoice2|clean\endcsname{0.0}
\expandafter\def\csname cvhi@ext1.ext1|paired_diff_default|perth|cosyvoice2|clean\endcsname{1.0}
\expandafter\def\csname cvd@ext1.ext1|paired_diff_default|perth|cosyvoice2|clean\endcsname{300}
\expandafter\def\csname cv@ext1.ext1|paired_diff_default|perth|f5tts|C0\endcsname{0.3}
\expandafter\def\csname cvlo@ext1.ext1|paired_diff_default|perth|f5tts|C0\endcsname{0.0}
\expandafter\def\csname cvhi@ext1.ext1|paired_diff_default|perth|f5tts|C0\endcsname{1.0}
\expandafter\def\csname cvd@ext1.ext1|paired_diff_default|perth|f5tts|C0\endcsname{298}
\expandafter\def\csname cv@ext1.ext1|paired_diff_default|perth|f5tts|C1b\endcsname{0.0}
\expandafter\def\csname cvlo@ext1.ext1|paired_diff_default|perth|f5tts|C1b\endcsname{-1.0}
\expandafter\def\csname cvhi@ext1.ext1|paired_diff_default|perth|f5tts|C1b\endcsname{1.0}
\expandafter\def\csname cvd@ext1.ext1|paired_diff_default|perth|f5tts|C1b\endcsname{298}
\expandafter\def\csname cv@ext1.ext1|paired_diff_default|perth|f5tts|P1\endcsname{-4.4}
\expandafter\def\csname cvlo@ext1.ext1|paired_diff_default|perth|f5tts|P1\endcsname{-8.9}
\expandafter\def\csname cvhi@ext1.ext1|paired_diff_default|perth|f5tts|P1\endcsname{0.0}
\expandafter\def\csname cvd@ext1.ext1|paired_diff_default|perth|f5tts|P1\endcsname{298}
\expandafter\def\csname cv@ext1.ext1|paired_diff_default|perth|f5tts|P1+A\endcsname{-7.7}
\expandafter\def\csname cvlo@ext1.ext1|paired_diff_default|perth|f5tts|P1+A\endcsname{-15.7}
\expandafter\def\csname cvhi@ext1.ext1|paired_diff_default|perth|f5tts|P1+A\endcsname{0.3}
\expandafter\def\csname cvd@ext1.ext1|paired_diff_default|perth|f5tts|P1+A\endcsname{298}
\expandafter\def\csname cv@ext1.ext1|paired_diff_default|perth|f5tts|P2\endcsname{-31.5}
\expandafter\def\csname cvlo@ext1.ext1|paired_diff_default|perth|f5tts|P2\endcsname{-38.2}
\expandafter\def\csname cvhi@ext1.ext1|paired_diff_default|perth|f5tts|P2\endcsname{-24.6}
\expandafter\def\csname cvd@ext1.ext1|paired_diff_default|perth|f5tts|P2\endcsname{298}
\expandafter\def\csname cv@ext1.ext1|paired_diff_default|perth|f5tts|P2+A\endcsname{-40.9}
\expandafter\def\csname cvlo@ext1.ext1|paired_diff_default|perth|f5tts|P2+A\endcsname{-50.3}
\expandafter\def\csname cvhi@ext1.ext1|paired_diff_default|perth|f5tts|P2+A\endcsname{-31.7}
\expandafter\def\csname cvd@ext1.ext1|paired_diff_default|perth|f5tts|P2+A\endcsname{298}
\expandafter\def\csname cv@ext1.ext1|paired_diff_default|perth|f5tts|P3\endcsname{-1.3}
\expandafter\def\csname cvlo@ext1.ext1|paired_diff_default|perth|f5tts|P3\endcsname{-9.5}
\expandafter\def\csname cvhi@ext1.ext1|paired_diff_default|perth|f5tts|P3\endcsname{7.4}
\expandafter\def\csname cvd@ext1.ext1|paired_diff_default|perth|f5tts|P3\endcsname{298}
\expandafter\def\csname cv@ext1.ext1|paired_diff_default|perth|f5tts|P3+A\endcsname{-8.4}
\expandafter\def\csname cvlo@ext1.ext1|paired_diff_default|perth|f5tts|P3+A\endcsname{-19.3}
\expandafter\def\csname cvhi@ext1.ext1|paired_diff_default|perth|f5tts|P3+A\endcsname{2.0}
\expandafter\def\csname cvd@ext1.ext1|paired_diff_default|perth|f5tts|P3+A\endcsname{298}
\expandafter\def\csname cv@ext1.ext1|paired_diff_default|perth|f5tts|P4a\endcsname{-14.1}
\expandafter\def\csname cvlo@ext1.ext1|paired_diff_default|perth|f5tts|P4a\endcsname{-25.2}
\expandafter\def\csname cvhi@ext1.ext1|paired_diff_default|perth|f5tts|P4a\endcsname{-3.4}
\expandafter\def\csname cvd@ext1.ext1|paired_diff_default|perth|f5tts|P4a\endcsname{298}
\expandafter\def\csname cv@ext1.ext1|paired_diff_default|perth|f5tts|P4a+A\endcsname{-1.7}
\expandafter\def\csname cvlo@ext1.ext1|paired_diff_default|perth|f5tts|P4a+A\endcsname{-8.8}
\expandafter\def\csname cvhi@ext1.ext1|paired_diff_default|perth|f5tts|P4a+A\endcsname{6.0}
\expandafter\def\csname cvd@ext1.ext1|paired_diff_default|perth|f5tts|P4a+A\endcsname{298}
\expandafter\def\csname cv@ext1.ext1|paired_diff_default|perth|f5tts|clean\endcsname{0.3}
\expandafter\def\csname cvlo@ext1.ext1|paired_diff_default|perth|f5tts|clean\endcsname{0.0}
\expandafter\def\csname cvhi@ext1.ext1|paired_diff_default|perth|f5tts|clean\endcsname{1.0}
\expandafter\def\csname cvd@ext1.ext1|paired_diff_default|perth|f5tts|clean\endcsname{298}
\expandafter\def\csname cv@ext1.ext1|paired_diff_default|timbre|chatterbox|C0\endcsname{0.0}
\expandafter\def\csname cvlo@ext1.ext1|paired_diff_default|timbre|chatterbox|C0\endcsname{0.0}
\expandafter\def\csname cvhi@ext1.ext1|paired_diff_default|timbre|chatterbox|C0\endcsname{0.0}
\expandafter\def\csname cvd@ext1.ext1|paired_diff_default|timbre|chatterbox|C0\endcsname{300}
\expandafter\def\csname cv@ext1.ext1|paired_diff_default|timbre|chatterbox|C1b\endcsname{-4.0}
\expandafter\def\csname cvlo@ext1.ext1|paired_diff_default|timbre|chatterbox|C1b\endcsname{-6.7}
\expandafter\def\csname cvhi@ext1.ext1|paired_diff_default|timbre|chatterbox|C1b\endcsname{-1.3}
\expandafter\def\csname cvd@ext1.ext1|paired_diff_default|timbre|chatterbox|C1b\endcsname{300}
\expandafter\def\csname cv@ext1.ext1|paired_diff_default|timbre|chatterbox|P1\endcsname{1.3}
\expandafter\def\csname cvlo@ext1.ext1|paired_diff_default|timbre|chatterbox|P1\endcsname{0.0}
\expandafter\def\csname cvhi@ext1.ext1|paired_diff_default|timbre|chatterbox|P1\endcsname{3.0}
\expandafter\def\csname cvd@ext1.ext1|paired_diff_default|timbre|chatterbox|P1\endcsname{300}
\expandafter\def\csname cv@ext1.ext1|paired_diff_default|timbre|chatterbox|P1+A\endcsname{1.0}
\expandafter\def\csname cvlo@ext1.ext1|paired_diff_default|timbre|chatterbox|P1+A\endcsname{-2.3}
\expandafter\def\csname cvhi@ext1.ext1|paired_diff_default|timbre|chatterbox|P1+A\endcsname{4.3}
\expandafter\def\csname cvd@ext1.ext1|paired_diff_default|timbre|chatterbox|P1+A\endcsname{300}
\expandafter\def\csname cv@ext1.ext1|paired_diff_default|timbre|chatterbox|P2\endcsname{5.7}
\expandafter\def\csname cvlo@ext1.ext1|paired_diff_default|timbre|chatterbox|P2\endcsname{0.7}
\expandafter\def\csname cvhi@ext1.ext1|paired_diff_default|timbre|chatterbox|P2\endcsname{10.7}
\expandafter\def\csname cvd@ext1.ext1|paired_diff_default|timbre|chatterbox|P2\endcsname{300}
\expandafter\def\csname cv@ext1.ext1|paired_diff_default|timbre|chatterbox|P2+A\endcsname{-1.7}
\expandafter\def\csname cvlo@ext1.ext1|paired_diff_default|timbre|chatterbox|P2+A\endcsname{-7.7}
\expandafter\def\csname cvhi@ext1.ext1|paired_diff_default|timbre|chatterbox|P2+A\endcsname{4.3}
\expandafter\def\csname cvd@ext1.ext1|paired_diff_default|timbre|chatterbox|P2+A\endcsname{300}
\expandafter\def\csname cv@ext1.ext1|paired_diff_default|timbre|chatterbox|P3\endcsname{-2.3}
\expandafter\def\csname cvlo@ext1.ext1|paired_diff_default|timbre|chatterbox|P3\endcsname{-7.6}
\expandafter\def\csname cvhi@ext1.ext1|paired_diff_default|timbre|chatterbox|P3\endcsname{3.2}
\expandafter\def\csname cvd@ext1.ext1|paired_diff_default|timbre|chatterbox|P3\endcsname{300}
\expandafter\def\csname cv@ext1.ext1|paired_diff_default|timbre|chatterbox|P3+A\endcsname{-8.0}
\expandafter\def\csname cvlo@ext1.ext1|paired_diff_default|timbre|chatterbox|P3+A\endcsname{-13.3}
\expandafter\def\csname cvhi@ext1.ext1|paired_diff_default|timbre|chatterbox|P3+A\endcsname{-2.9}
\expandafter\def\csname cvd@ext1.ext1|paired_diff_default|timbre|chatterbox|P3+A\endcsname{300}
\expandafter\def\csname cv@ext1.ext1|paired_diff_default|timbre|chatterbox|P4a\endcsname{-1.7}
\expandafter\def\csname cvlo@ext1.ext1|paired_diff_default|timbre|chatterbox|P4a\endcsname{-5.3}
\expandafter\def\csname cvhi@ext1.ext1|paired_diff_default|timbre|chatterbox|P4a\endcsname{1.7}
\expandafter\def\csname cvd@ext1.ext1|paired_diff_default|timbre|chatterbox|P4a\endcsname{300}
\expandafter\def\csname cv@ext1.ext1|paired_diff_default|timbre|chatterbox|P4a+A\endcsname{-5.0}
\expandafter\def\csname cvlo@ext1.ext1|paired_diff_default|timbre|chatterbox|P4a+A\endcsname{-7.9}
\expandafter\def\csname cvhi@ext1.ext1|paired_diff_default|timbre|chatterbox|P4a+A\endcsname{-2.7}
\expandafter\def\csname cvd@ext1.ext1|paired_diff_default|timbre|chatterbox|P4a+A\endcsname{300}
\expandafter\def\csname cv@ext1.ext1|paired_diff_default|timbre|chatterbox|clean\endcsname{0.0}
\expandafter\def\csname cvlo@ext1.ext1|paired_diff_default|timbre|chatterbox|clean\endcsname{0.0}
\expandafter\def\csname cvhi@ext1.ext1|paired_diff_default|timbre|chatterbox|clean\endcsname{0.0}
\expandafter\def\csname cvd@ext1.ext1|paired_diff_default|timbre|chatterbox|clean\endcsname{300}
\expandafter\def\csname cv@ext1.ext1|paired_diff_default|timbre|cosyvoice2|C0\endcsname{0.0}
\expandafter\def\csname cvlo@ext1.ext1|paired_diff_default|timbre|cosyvoice2|C0\endcsname{0.0}
\expandafter\def\csname cvhi@ext1.ext1|paired_diff_default|timbre|cosyvoice2|C0\endcsname{0.0}
\expandafter\def\csname cvd@ext1.ext1|paired_diff_default|timbre|cosyvoice2|C0\endcsname{300}
\expandafter\def\csname cv@ext1.ext1|paired_diff_default|timbre|cosyvoice2|C1b\endcsname{-3.3}
\expandafter\def\csname cvlo@ext1.ext1|paired_diff_default|timbre|cosyvoice2|C1b\endcsname{-6.4}
\expandafter\def\csname cvhi@ext1.ext1|paired_diff_default|timbre|cosyvoice2|C1b\endcsname{-0.3}
\expandafter\def\csname cvd@ext1.ext1|paired_diff_default|timbre|cosyvoice2|C1b\endcsname{300}
\expandafter\def\csname cv@ext1.ext1|paired_diff_default|timbre|cosyvoice2|P1\endcsname{-0.3}
\expandafter\def\csname cvlo@ext1.ext1|paired_diff_default|timbre|cosyvoice2|P1\endcsname{-2.6}
\expandafter\def\csname cvhi@ext1.ext1|paired_diff_default|timbre|cosyvoice2|P1\endcsname{1.7}
\expandafter\def\csname cvd@ext1.ext1|paired_diff_default|timbre|cosyvoice2|P1\endcsname{300}
\expandafter\def\csname cv@ext1.ext1|paired_diff_default|timbre|cosyvoice2|P1+A\endcsname{2.0}
\expandafter\def\csname cvlo@ext1.ext1|paired_diff_default|timbre|cosyvoice2|P1+A\endcsname{-1.0}
\expandafter\def\csname cvhi@ext1.ext1|paired_diff_default|timbre|cosyvoice2|P1+A\endcsname{5.0}
\expandafter\def\csname cvd@ext1.ext1|paired_diff_default|timbre|cosyvoice2|P1+A\endcsname{300}
\expandafter\def\csname cv@ext1.ext1|paired_diff_default|timbre|cosyvoice2|P2\endcsname{3.3}
\expandafter\def\csname cvlo@ext1.ext1|paired_diff_default|timbre|cosyvoice2|P2\endcsname{-1.0}
\expandafter\def\csname cvhi@ext1.ext1|paired_diff_default|timbre|cosyvoice2|P2\endcsname{8.1}
\expandafter\def\csname cvd@ext1.ext1|paired_diff_default|timbre|cosyvoice2|P2\endcsname{300}
\expandafter\def\csname cv@ext1.ext1|paired_diff_default|timbre|cosyvoice2|P2+A\endcsname{4.3}
\expandafter\def\csname cvlo@ext1.ext1|paired_diff_default|timbre|cosyvoice2|P2+A\endcsname{-1.4}
\expandafter\def\csname cvhi@ext1.ext1|paired_diff_default|timbre|cosyvoice2|P2+A\endcsname{10.0}
\expandafter\def\csname cvd@ext1.ext1|paired_diff_default|timbre|cosyvoice2|P2+A\endcsname{300}
\expandafter\def\csname cv@ext1.ext1|paired_diff_default|timbre|cosyvoice2|P3\endcsname{2.0}
\expandafter\def\csname cvlo@ext1.ext1|paired_diff_default|timbre|cosyvoice2|P3\endcsname{-3.7}
\expandafter\def\csname cvhi@ext1.ext1|paired_diff_default|timbre|cosyvoice2|P3\endcsname{7.9}
\expandafter\def\csname cvd@ext1.ext1|paired_diff_default|timbre|cosyvoice2|P3\endcsname{300}
\expandafter\def\csname cv@ext1.ext1|paired_diff_default|timbre|cosyvoice2|P3+A\endcsname{-5.7}
\expandafter\def\csname cvlo@ext1.ext1|paired_diff_default|timbre|cosyvoice2|P3+A\endcsname{-10.7}
\expandafter\def\csname cvhi@ext1.ext1|paired_diff_default|timbre|cosyvoice2|P3+A\endcsname{-0.3}
\expandafter\def\csname cvd@ext1.ext1|paired_diff_default|timbre|cosyvoice2|P3+A\endcsname{300}
\expandafter\def\csname cv@ext1.ext1|paired_diff_default|timbre|cosyvoice2|P4a\endcsname{-1.7}
\expandafter\def\csname cvlo@ext1.ext1|paired_diff_default|timbre|cosyvoice2|P4a\endcsname{-5.3}
\expandafter\def\csname cvhi@ext1.ext1|paired_diff_default|timbre|cosyvoice2|P4a\endcsname{2.0}
\expandafter\def\csname cvd@ext1.ext1|paired_diff_default|timbre|cosyvoice2|P4a\endcsname{300}
\expandafter\def\csname cv@ext1.ext1|paired_diff_default|timbre|cosyvoice2|P4a+A\endcsname{-3.7}
\expandafter\def\csname cvlo@ext1.ext1|paired_diff_default|timbre|cosyvoice2|P4a+A\endcsname{-6.7}
\expandafter\def\csname cvhi@ext1.ext1|paired_diff_default|timbre|cosyvoice2|P4a+A\endcsname{-0.7}
\expandafter\def\csname cvd@ext1.ext1|paired_diff_default|timbre|cosyvoice2|P4a+A\endcsname{300}
\expandafter\def\csname cv@ext1.ext1|paired_diff_default|timbre|cosyvoice2|clean\endcsname{0.0}
\expandafter\def\csname cvlo@ext1.ext1|paired_diff_default|timbre|cosyvoice2|clean\endcsname{0.0}
\expandafter\def\csname cvhi@ext1.ext1|paired_diff_default|timbre|cosyvoice2|clean\endcsname{0.0}
\expandafter\def\csname cvd@ext1.ext1|paired_diff_default|timbre|cosyvoice2|clean\endcsname{300}
\expandafter\def\csname cv@ext1.ext1|paired_diff_default|timbre|f5tts|C0\endcsname{0.0}
\expandafter\def\csname cvlo@ext1.ext1|paired_diff_default|timbre|f5tts|C0\endcsname{0.0}
\expandafter\def\csname cvhi@ext1.ext1|paired_diff_default|timbre|f5tts|C0\endcsname{0.0}
\expandafter\def\csname cvd@ext1.ext1|paired_diff_default|timbre|f5tts|C0\endcsname{298}
\expandafter\def\csname cv@ext1.ext1|paired_diff_default|timbre|f5tts|C1b\endcsname{-3.0}
\expandafter\def\csname cvlo@ext1.ext1|paired_diff_default|timbre|f5tts|C1b\endcsname{-6.1}
\expandafter\def\csname cvhi@ext1.ext1|paired_diff_default|timbre|f5tts|C1b\endcsname{0.0}
\expandafter\def\csname cvd@ext1.ext1|paired_diff_default|timbre|f5tts|C1b\endcsname{298}
\expandafter\def\csname cv@ext1.ext1|paired_diff_default|timbre|f5tts|P1\endcsname{-0.7}
\expandafter\def\csname cvlo@ext1.ext1|paired_diff_default|timbre|f5tts|P1\endcsname{-2.4}
\expandafter\def\csname cvhi@ext1.ext1|paired_diff_default|timbre|f5tts|P1\endcsname{1.0}
\expandafter\def\csname cvd@ext1.ext1|paired_diff_default|timbre|f5tts|P1\endcsname{298}
\expandafter\def\csname cv@ext1.ext1|paired_diff_default|timbre|f5tts|P1+A\endcsname{-1.0}
\expandafter\def\csname cvlo@ext1.ext1|paired_diff_default|timbre|f5tts|P1+A\endcsname{-4.8}
\expandafter\def\csname cvhi@ext1.ext1|paired_diff_default|timbre|f5tts|P1+A\endcsname{3.0}
\expandafter\def\csname cvd@ext1.ext1|paired_diff_default|timbre|f5tts|P1+A\endcsname{298}
\expandafter\def\csname cv@ext1.ext1|paired_diff_default|timbre|f5tts|P2\endcsname{-4.7}
\expandafter\def\csname cvlo@ext1.ext1|paired_diff_default|timbre|f5tts|P2\endcsname{-10.6}
\expandafter\def\csname cvhi@ext1.ext1|paired_diff_default|timbre|f5tts|P2\endcsname{1.4}
\expandafter\def\csname cvd@ext1.ext1|paired_diff_default|timbre|f5tts|P2\endcsname{298}
\expandafter\def\csname cv@ext1.ext1|paired_diff_default|timbre|f5tts|P2+A\endcsname{-9.1}
\expandafter\def\csname cvlo@ext1.ext1|paired_diff_default|timbre|f5tts|P2+A\endcsname{-15.4}
\expandafter\def\csname cvhi@ext1.ext1|paired_diff_default|timbre|f5tts|P2+A\endcsname{-2.7}
\expandafter\def\csname cvd@ext1.ext1|paired_diff_default|timbre|f5tts|P2+A\endcsname{298}
\expandafter\def\csname cv@ext1.ext1|paired_diff_default|timbre|f5tts|P3\endcsname{-5.7}
\expandafter\def\csname cvlo@ext1.ext1|paired_diff_default|timbre|f5tts|P3\endcsname{-11.7}
\expandafter\def\csname cvhi@ext1.ext1|paired_diff_default|timbre|f5tts|P3\endcsname{0.0}
\expandafter\def\csname cvd@ext1.ext1|paired_diff_default|timbre|f5tts|P3\endcsname{298}
\expandafter\def\csname cv@ext1.ext1|paired_diff_default|timbre|f5tts|P3+A\endcsname{-10.1}
\expandafter\def\csname cvlo@ext1.ext1|paired_diff_default|timbre|f5tts|P3+A\endcsname{-15.7}
\expandafter\def\csname cvhi@ext1.ext1|paired_diff_default|timbre|f5tts|P3+A\endcsname{-4.4}
\expandafter\def\csname cvd@ext1.ext1|paired_diff_default|timbre|f5tts|P3+A\endcsname{298}
\expandafter\def\csname cv@ext1.ext1|paired_diff_default|timbre|f5tts|P4a\endcsname{-2.4}
\expandafter\def\csname cvlo@ext1.ext1|paired_diff_default|timbre|f5tts|P4a\endcsname{-6.7}
\expandafter\def\csname cvhi@ext1.ext1|paired_diff_default|timbre|f5tts|P4a\endcsname{1.7}
\expandafter\def\csname cvd@ext1.ext1|paired_diff_default|timbre|f5tts|P4a\endcsname{298}
\expandafter\def\csname cv@ext1.ext1|paired_diff_default|timbre|f5tts|P4a+A\endcsname{-3.4}
\expandafter\def\csname cvlo@ext1.ext1|paired_diff_default|timbre|f5tts|P4a+A\endcsname{-7.0}
\expandafter\def\csname cvhi@ext1.ext1|paired_diff_default|timbre|f5tts|P4a+A\endcsname{0.0}
\expandafter\def\csname cvd@ext1.ext1|paired_diff_default|timbre|f5tts|P4a+A\endcsname{298}
\expandafter\def\csname cv@ext1.ext1|paired_diff_default|timbre|f5tts|clean\endcsname{0.0}
\expandafter\def\csname cvlo@ext1.ext1|paired_diff_default|timbre|f5tts|clean\endcsname{0.0}
\expandafter\def\csname cvhi@ext1.ext1|paired_diff_default|timbre|f5tts|clean\endcsname{0.0}
\expandafter\def\csname cvd@ext1.ext1|paired_diff_default|timbre|f5tts|clean\endcsname{298}
\expandafter\def\csname cv@ext1.ext1|prediction_1\endcsname{True}
\expandafter\def\csname cv@ext1.ext1|prediction_2\endcsname{True}
\expandafter\def\csname cv@ext1.ext1|prediction_3\endcsname{True}
\expandafter\def\csname cv@ext1.ext1|prediction_4\endcsname{True}
\expandafter\def\csname cv@ext1.ext1|prediction_5\endcsname{True}
\expandafter\def\csname cv@ext1.ext1|quality_median|audioseal_base_a0.5|chatterbox|utmos\endcsname{4.46}
\expandafter\def\csname cvd@ext1.ext1|quality_median|audioseal_base_a0.5|chatterbox|utmos\endcsname{300}
\expandafter\def\csname cv@ext1.ext1|quality_median|audioseal_base_a0.5|chatterbox|visqol\endcsname{4.64}
\expandafter\def\csname cvd@ext1.ext1|quality_median|audioseal_base_a0.5|chatterbox|visqol\endcsname{300}
\expandafter\def\csname cv@ext1.ext1|quality_median|audioseal_base_a0.5|cosyvoice2|utmos\endcsname{4.48}
\expandafter\def\csname cvd@ext1.ext1|quality_median|audioseal_base_a0.5|cosyvoice2|utmos\endcsname{300}
\expandafter\def\csname cv@ext1.ext1|quality_median|audioseal_base_a0.5|cosyvoice2|visqol\endcsname{4.61}
\expandafter\def\csname cvd@ext1.ext1|quality_median|audioseal_base_a0.5|cosyvoice2|visqol\endcsname{300}
\expandafter\def\csname cv@ext1.ext1|quality_median|audioseal_base_a0.5|f5tts|utmos\endcsname{3.58}
\expandafter\def\csname cvd@ext1.ext1|quality_median|audioseal_base_a0.5|f5tts|utmos\endcsname{298}
\expandafter\def\csname cv@ext1.ext1|quality_median|audioseal_base_a0.5|f5tts|visqol\endcsname{4.62}
\expandafter\def\csname cvd@ext1.ext1|quality_median|audioseal_base_a0.5|f5tts|visqol\endcsname{298}
\expandafter\def\csname cv@ext1.ext1|quality_median|audioseal_base|chatterbox|utmos\endcsname{4.45}
\expandafter\def\csname cvd@ext1.ext1|quality_median|audioseal_base|chatterbox|utmos\endcsname{300}
\expandafter\def\csname cv@ext1.ext1|quality_median|audioseal_base|chatterbox|visqol\endcsname{4.52}
\expandafter\def\csname cvd@ext1.ext1|quality_median|audioseal_base|chatterbox|visqol\endcsname{300}
\expandafter\def\csname cv@ext1.ext1|quality_median|audioseal_base|cosyvoice2|utmos\endcsname{4.47}
\expandafter\def\csname cvd@ext1.ext1|quality_median|audioseal_base|cosyvoice2|utmos\endcsname{300}
\expandafter\def\csname cv@ext1.ext1|quality_median|audioseal_base|cosyvoice2|visqol\endcsname{4.28}
\expandafter\def\csname cvd@ext1.ext1|quality_median|audioseal_base|cosyvoice2|visqol\endcsname{300}
\expandafter\def\csname cv@ext1.ext1|quality_median|audioseal_base|f5tts|utmos\endcsname{3.56}
\expandafter\def\csname cvd@ext1.ext1|quality_median|audioseal_base|f5tts|utmos\endcsname{298}
\expandafter\def\csname cv@ext1.ext1|quality_median|audioseal_base|f5tts|visqol\endcsname{4.36}
\expandafter\def\csname cvd@ext1.ext1|quality_median|audioseal_base|f5tts|visqol\endcsname{298}
\expandafter\def\csname cv@ext1.ext1|quality_median|audioseal_streaming_a0.5|chatterbox|utmos\endcsname{4.42}
\expandafter\def\csname cvd@ext1.ext1|quality_median|audioseal_streaming_a0.5|chatterbox|utmos\endcsname{300}
\expandafter\def\csname cv@ext1.ext1|quality_median|audioseal_streaming_a0.5|chatterbox|visqol\endcsname{4.50}
\expandafter\def\csname cvd@ext1.ext1|quality_median|audioseal_streaming_a0.5|chatterbox|visqol\endcsname{300}
\expandafter\def\csname cv@ext1.ext1|quality_median|audioseal_streaming_a0.5|cosyvoice2|utmos\endcsname{4.44}
\expandafter\def\csname cvd@ext1.ext1|quality_median|audioseal_streaming_a0.5|cosyvoice2|utmos\endcsname{300}
\expandafter\def\csname cv@ext1.ext1|quality_median|audioseal_streaming_a0.5|cosyvoice2|visqol\endcsname{4.48}
\expandafter\def\csname cvd@ext1.ext1|quality_median|audioseal_streaming_a0.5|cosyvoice2|visqol\endcsname{300}
\expandafter\def\csname cv@ext1.ext1|quality_median|audioseal_streaming_a0.5|f5tts|utmos\endcsname{3.54}
\expandafter\def\csname cvd@ext1.ext1|quality_median|audioseal_streaming_a0.5|f5tts|utmos\endcsname{298}
\expandafter\def\csname cv@ext1.ext1|quality_median|audioseal_streaming_a0.5|f5tts|visqol\endcsname{4.46}
\expandafter\def\csname cvd@ext1.ext1|quality_median|audioseal_streaming_a0.5|f5tts|visqol\endcsname{298}
\expandafter\def\csname cv@ext1.ext1|quality_median|aware_tol9|chatterbox|utmos\endcsname{4.44}
\expandafter\def\csname cvd@ext1.ext1|quality_median|aware_tol9|chatterbox|utmos\endcsname{300}
\expandafter\def\csname cv@ext1.ext1|quality_median|aware_tol9|chatterbox|visqol\endcsname{4.56}
\expandafter\def\csname cvd@ext1.ext1|quality_median|aware_tol9|chatterbox|visqol\endcsname{300}
\expandafter\def\csname cv@ext1.ext1|quality_median|aware_tol9|cosyvoice2|utmos\endcsname{4.46}
\expandafter\def\csname cvd@ext1.ext1|quality_median|aware_tol9|cosyvoice2|utmos\endcsname{300}
\expandafter\def\csname cv@ext1.ext1|quality_median|aware_tol9|cosyvoice2|visqol\endcsname{4.52}
\expandafter\def\csname cvd@ext1.ext1|quality_median|aware_tol9|cosyvoice2|visqol\endcsname{300}
\expandafter\def\csname cv@ext1.ext1|quality_median|aware_tol9|f5tts|utmos\endcsname{3.50}
\expandafter\def\csname cvd@ext1.ext1|quality_median|aware_tol9|f5tts|utmos\endcsname{298}
\expandafter\def\csname cv@ext1.ext1|quality_median|aware_tol9|f5tts|visqol\endcsname{4.55}
\expandafter\def\csname cvd@ext1.ext1|quality_median|aware_tol9|f5tts|visqol\endcsname{298}
\expandafter\def\csname cv@ext1.ext1|quality_median|aware|chatterbox|utmos\endcsname{4.42}
\expandafter\def\csname cvd@ext1.ext1|quality_median|aware|chatterbox|utmos\endcsname{300}
\expandafter\def\csname cv@ext1.ext1|quality_median|aware|chatterbox|visqol\endcsname{4.50}
\expandafter\def\csname cvd@ext1.ext1|quality_median|aware|chatterbox|visqol\endcsname{300}
\expandafter\def\csname cv@ext1.ext1|quality_median|aware|cosyvoice2|utmos\endcsname{4.45}
\expandafter\def\csname cvd@ext1.ext1|quality_median|aware|cosyvoice2|utmos\endcsname{300}
\expandafter\def\csname cv@ext1.ext1|quality_median|aware|cosyvoice2|visqol\endcsname{4.44}
\expandafter\def\csname cvd@ext1.ext1|quality_median|aware|cosyvoice2|visqol\endcsname{300}
\expandafter\def\csname cv@ext1.ext1|quality_median|aware|f5tts|utmos\endcsname{3.44}
\expandafter\def\csname cvd@ext1.ext1|quality_median|aware|f5tts|utmos\endcsname{298}
\expandafter\def\csname cv@ext1.ext1|quality_median|aware|f5tts|visqol\endcsname{4.47}
\expandafter\def\csname cvd@ext1.ext1|quality_median|aware|f5tts|visqol\endcsname{298}
\expandafter\def\csname cv@ext1.ext1|quality_median|craw|chatterbox|utmos\endcsname{4.19}
\expandafter\def\csname cvd@ext1.ext1|quality_median|craw|chatterbox|utmos\endcsname{300}
\expandafter\def\csname cv@ext1.ext1|quality_median|craw|chatterbox|visqol\endcsname{2.69}
\expandafter\def\csname cvd@ext1.ext1|quality_median|craw|chatterbox|visqol\endcsname{300}
\expandafter\def\csname cv@ext1.ext1|quality_median|craw|cosyvoice2|utmos\endcsname{4.21}
\expandafter\def\csname cvd@ext1.ext1|quality_median|craw|cosyvoice2|utmos\endcsname{300}
\expandafter\def\csname cv@ext1.ext1|quality_median|craw|cosyvoice2|visqol\endcsname{2.33}
\expandafter\def\csname cvd@ext1.ext1|quality_median|craw|cosyvoice2|visqol\endcsname{300}
\expandafter\def\csname cv@ext1.ext1|quality_median|craw|f5tts|utmos\endcsname{3.16}
\expandafter\def\csname cvd@ext1.ext1|quality_median|craw|f5tts|utmos\endcsname{298}
\expandafter\def\csname cv@ext1.ext1|quality_median|craw|f5tts|visqol\endcsname{2.90}
\expandafter\def\csname cvd@ext1.ext1|quality_median|craw|f5tts|visqol\endcsname{298}
\expandafter\def\csname cv@ext1.ext1|quality_median|perth|chatterbox|utmos\endcsname{4.45}
\expandafter\def\csname cvd@ext1.ext1|quality_median|perth|chatterbox|utmos\endcsname{300}
\expandafter\def\csname cv@ext1.ext1|quality_median|perth|chatterbox|visqol\endcsname{4.52}
\expandafter\def\csname cvd@ext1.ext1|quality_median|perth|chatterbox|visqol\endcsname{300}
\expandafter\def\csname cv@ext1.ext1|quality_median|perth|cosyvoice2|utmos\endcsname{4.47}
\expandafter\def\csname cvd@ext1.ext1|quality_median|perth|cosyvoice2|utmos\endcsname{300}
\expandafter\def\csname cv@ext1.ext1|quality_median|perth|cosyvoice2|visqol\endcsname{4.47}
\expandafter\def\csname cvd@ext1.ext1|quality_median|perth|cosyvoice2|visqol\endcsname{300}
\expandafter\def\csname cv@ext1.ext1|quality_median|perth|f5tts|utmos\endcsname{3.55}
\expandafter\def\csname cvd@ext1.ext1|quality_median|perth|f5tts|utmos\endcsname{298}
\expandafter\def\csname cv@ext1.ext1|quality_median|perth|f5tts|visqol\endcsname{4.52}
\expandafter\def\csname cvd@ext1.ext1|quality_median|perth|f5tts|visqol\endcsname{298}
\expandafter\def\csname cv@ext1.ext1|quality_median|timbre|chatterbox|utmos\endcsname{4.33}
\expandafter\def\csname cvd@ext1.ext1|quality_median|timbre|chatterbox|utmos\endcsname{300}
\expandafter\def\csname cv@ext1.ext1|quality_median|timbre|chatterbox|visqol\endcsname{3.71}
\expandafter\def\csname cvd@ext1.ext1|quality_median|timbre|chatterbox|visqol\endcsname{300}
\expandafter\def\csname cv@ext1.ext1|quality_median|timbre|cosyvoice2|utmos\endcsname{4.35}
\expandafter\def\csname cvd@ext1.ext1|quality_median|timbre|cosyvoice2|utmos\endcsname{300}
\expandafter\def\csname cv@ext1.ext1|quality_median|timbre|cosyvoice2|visqol\endcsname{3.51}
\expandafter\def\csname cvd@ext1.ext1|quality_median|timbre|cosyvoice2|visqol\endcsname{300}
\expandafter\def\csname cv@ext1.ext1|quality_median|timbre|f5tts|utmos\endcsname{3.38}
\expandafter\def\csname cvd@ext1.ext1|quality_median|timbre|f5tts|utmos\endcsname{298}
\expandafter\def\csname cv@ext1.ext1|quality_median|timbre|f5tts|visqol\endcsname{3.75}
\expandafter\def\csname cvd@ext1.ext1|quality_median|timbre|f5tts|visqol\endcsname{298}
\expandafter\def\csname cv@ext1.ext1|quality_median|unmarked|chatterbox|utmos\endcsname{4.46}
\expandafter\def\csname cvd@ext1.ext1|quality_median|unmarked|chatterbox|utmos\endcsname{300}
\expandafter\def\csname cv@ext1.ext1|quality_median|unmarked|chatterbox|visqol\endcsname{4.66}
\expandafter\def\csname cvd@ext1.ext1|quality_median|unmarked|chatterbox|visqol\endcsname{300}
\expandafter\def\csname cv@ext1.ext1|quality_median|unmarked|cosyvoice2|utmos\endcsname{4.48}
\expandafter\def\csname cvd@ext1.ext1|quality_median|unmarked|cosyvoice2|utmos\endcsname{300}
\expandafter\def\csname cv@ext1.ext1|quality_median|unmarked|cosyvoice2|visqol\endcsname{4.64}
\expandafter\def\csname cvd@ext1.ext1|quality_median|unmarked|cosyvoice2|visqol\endcsname{300}
\expandafter\def\csname cv@ext1.ext1|quality_median|unmarked|f5tts|utmos\endcsname{3.58}
\expandafter\def\csname cvd@ext1.ext1|quality_median|unmarked|f5tts|utmos\endcsname{298}
\expandafter\def\csname cv@ext1.ext1|quality_median|unmarked|f5tts|visqol\endcsname{4.65}
\expandafter\def\csname cvd@ext1.ext1|quality_median|unmarked|f5tts|visqol\endcsname{298}
\expandafter\def\csname cv@ext1.ext1|valid_items|chatterbox\endcsname{300}
\expandafter\def\csname cvn@ext1.ext1|valid_items|chatterbox\endcsname{300}
\expandafter\def\csname cvd@ext1.ext1|valid_items|chatterbox\endcsname{300}
\expandafter\def\csname cv@ext1.ext1|valid_items|cosyvoice2\endcsname{300}
\expandafter\def\csname cvn@ext1.ext1|valid_items|cosyvoice2\endcsname{300}
\expandafter\def\csname cvd@ext1.ext1|valid_items|cosyvoice2\endcsname{300}
\expandafter\def\csname cv@ext1.ext1|valid_items|f5tts\endcsname{298}
\expandafter\def\csname cvn@ext1.ext1|valid_items|f5tts\endcsname{298}
\expandafter\def\csname cvd@ext1.ext1|valid_items|f5tts\endcsname{300}
\expandafter\def\csname cv@g0.appraisal_A_lag_gain_comp_snr_C0_vs_C0A_median_db\endcsname{22.5}
\expandafter\def\csname cv@g0.appraisal_C0+A_hop_records_complete\endcsname{5{,}559}
\expandafter\def\csname cvn@g0.appraisal_C0+A_hop_records_complete\endcsname{5{,}559}
\expandafter\def\csname cvd@g0.appraisal_C0+A_hop_records_complete\endcsname{5{,}559}
\expandafter\def\csname cv@g0.appraisal_C0+A_valid_negatives\endcsname{5{,}559}
\expandafter\def\csname cvn@g0.appraisal_C0+A_valid_negatives\endcsname{5{,}559}
\expandafter\def\csname cvd@g0.appraisal_C0+A_valid_negatives\endcsname{5{,}559}
\expandafter\def\csname cv@g0.appraisal_C0A_differs_from_C0\endcsname{5{,}559}
\expandafter\def\csname cvn@g0.appraisal_C0A_differs_from_C0\endcsname{5{,}559}
\expandafter\def\csname cvd@g0.appraisal_C0A_differs_from_C0\endcsname{5{,}559}
\expandafter\def\csname cv@g0.appraisal_C0_clipped_samples\endcsname{0}
\expandafter\def\csname cv@g0.appraisal_C0_hop_records_complete\endcsname{5{,}559}
\expandafter\def\csname cvn@g0.appraisal_C0_hop_records_complete\endcsname{5{,}559}
\expandafter\def\csname cvd@g0.appraisal_C0_hop_records_complete\endcsname{5{,}559}
\expandafter\def\csname cv@g0.appraisal_C0_identity_within_1LSB\endcsname{5{,}559}
\expandafter\def\csname cvn@g0.appraisal_C0_identity_within_1LSB\endcsname{5{,}559}
\expandafter\def\csname cvd@g0.appraisal_C0_identity_within_1LSB\endcsname{5{,}559}
\expandafter\def\csname cv@g0.appraisal_C0_valid_negatives\endcsname{5{,}559}
\expandafter\def\csname cvn@g0.appraisal_C0_valid_negatives\endcsname{5{,}559}
\expandafter\def\csname cvd@g0.appraisal_C0_valid_negatives\endcsname{5{,}559}
\expandafter\def\csname cv@g0.appraisal_C1a_clipped_samples\endcsname{39}
\expandafter\def\csname cv@g0.appraisal_C1a_hop_records_complete\endcsname{5{,}559}
\expandafter\def\csname cvn@g0.appraisal_C1a_hop_records_complete\endcsname{5{,}559}
\expandafter\def\csname cvd@g0.appraisal_C1a_hop_records_complete\endcsname{5{,}559}
\expandafter\def\csname cv@g0.appraisal_C1a_valid_negatives\endcsname{5{,}559}
\expandafter\def\csname cvn@g0.appraisal_C1a_valid_negatives\endcsname{5{,}559}
\expandafter\def\csname cvd@g0.appraisal_C1a_valid_negatives\endcsname{5{,}559}
\expandafter\def\csname cv@g0.appraisal_C1b+A_hop_records_complete\endcsname{5{,}559}
\expandafter\def\csname cvn@g0.appraisal_C1b+A_hop_records_complete\endcsname{5{,}559}
\expandafter\def\csname cvd@g0.appraisal_C1b+A_hop_records_complete\endcsname{5{,}559}
\expandafter\def\csname cv@g0.appraisal_C1b+A_valid_negatives\endcsname{5{,}559}
\expandafter\def\csname cvn@g0.appraisal_C1b+A_valid_negatives\endcsname{5{,}559}
\expandafter\def\csname cvd@g0.appraisal_C1b+A_valid_negatives\endcsname{5{,}559}
\expandafter\def\csname cv@g0.appraisal_C1b_clipped_samples\endcsname{25}
\expandafter\def\csname cv@g0.appraisal_C1b_hop_records_complete\endcsname{5{,}559}
\expandafter\def\csname cvn@g0.appraisal_C1b_hop_records_complete\endcsname{5{,}559}
\expandafter\def\csname cvd@g0.appraisal_C1b_hop_records_complete\endcsname{5{,}559}
\expandafter\def\csname cv@g0.appraisal_C1b_valid_negatives\endcsname{5{,}559}
\expandafter\def\csname cvn@g0.appraisal_C1b_valid_negatives\endcsname{5{,}559}
\expandafter\def\csname cvd@g0.appraisal_C1b_valid_negatives\endcsname{5{,}559}
\expandafter\def\csname cv@g0.appraisal_O16_clipped_samples\endcsname{0}
\expandafter\def\csname cv@g0.appraisal_O16_hop_records_complete\endcsname{5{,}559}
\expandafter\def\csname cvn@g0.appraisal_O16_hop_records_complete\endcsname{5{,}559}
\expandafter\def\csname cvd@g0.appraisal_O16_hop_records_complete\endcsname{5{,}559}
\expandafter\def\csname cv@g0.appraisal_O16_valid_negatives\endcsname{5{,}559}
\expandafter\def\csname cvn@g0.appraisal_O16_valid_negatives\endcsname{5{,}559}
\expandafter\def\csname cvd@g0.appraisal_O16_valid_negatives\endcsname{5{,}559}
\expandafter\def\csname cv@g0.appraisal_P1+A_hop_records_complete\endcsname{5{,}559}
\expandafter\def\csname cvn@g0.appraisal_P1+A_hop_records_complete\endcsname{5{,}559}
\expandafter\def\csname cvd@g0.appraisal_P1+A_hop_records_complete\endcsname{5{,}559}
\expandafter\def\csname cv@g0.appraisal_P1+A_valid_negatives\endcsname{5{,}559}
\expandafter\def\csname cvn@g0.appraisal_P1+A_valid_negatives\endcsname{5{,}559}
\expandafter\def\csname cvd@g0.appraisal_P1+A_valid_negatives\endcsname{5{,}559}
\expandafter\def\csname cv@g0.appraisal_P1_clipped_samples\endcsname{0}
\expandafter\def\csname cv@g0.appraisal_P1_hop_records_complete\endcsname{5{,}559}
\expandafter\def\csname cvn@g0.appraisal_P1_hop_records_complete\endcsname{5{,}559}
\expandafter\def\csname cvd@g0.appraisal_P1_hop_records_complete\endcsname{5{,}559}
\expandafter\def\csname cv@g0.appraisal_P1_valid_negatives\endcsname{5{,}559}
\expandafter\def\csname cvn@g0.appraisal_P1_valid_negatives\endcsname{5{,}559}
\expandafter\def\csname cvd@g0.appraisal_P1_valid_negatives\endcsname{5{,}559}
\expandafter\def\csname cv@g0.appraisal_P2+A_hop_records_complete\endcsname{5{,}559}
\expandafter\def\csname cvn@g0.appraisal_P2+A_hop_records_complete\endcsname{5{,}559}
\expandafter\def\csname cvd@g0.appraisal_P2+A_hop_records_complete\endcsname{5{,}559}
\expandafter\def\csname cv@g0.appraisal_P2+A_valid_negatives\endcsname{5{,}559}
\expandafter\def\csname cvn@g0.appraisal_P2+A_valid_negatives\endcsname{5{,}559}
\expandafter\def\csname cvd@g0.appraisal_P2+A_valid_negatives\endcsname{5{,}559}
\expandafter\def\csname cv@g0.appraisal_P2_clipped_samples\endcsname{0}
\expandafter\def\csname cv@g0.appraisal_P2_hop_records_complete\endcsname{5{,}559}
\expandafter\def\csname cvn@g0.appraisal_P2_hop_records_complete\endcsname{5{,}559}
\expandafter\def\csname cvd@g0.appraisal_P2_hop_records_complete\endcsname{5{,}559}
\expandafter\def\csname cv@g0.appraisal_P2_valid_negatives\endcsname{5{,}559}
\expandafter\def\csname cvn@g0.appraisal_P2_valid_negatives\endcsname{5{,}559}
\expandafter\def\csname cvd@g0.appraisal_P2_valid_negatives\endcsname{5{,}559}
\expandafter\def\csname cv@g0.appraisal_P3+A_hop_records_complete\endcsname{5{,}559}
\expandafter\def\csname cvn@g0.appraisal_P3+A_hop_records_complete\endcsname{5{,}559}
\expandafter\def\csname cvd@g0.appraisal_P3+A_hop_records_complete\endcsname{5{,}559}
\expandafter\def\csname cv@g0.appraisal_P3+A_valid_negatives\endcsname{5{,}559}
\expandafter\def\csname cvn@g0.appraisal_P3+A_valid_negatives\endcsname{5{,}559}
\expandafter\def\csname cvd@g0.appraisal_P3+A_valid_negatives\endcsname{5{,}559}
\expandafter\def\csname cv@g0.appraisal_P3_clipped_samples\endcsname{17}
\expandafter\def\csname cv@g0.appraisal_P3_hop_records_complete\endcsname{5{,}559}
\expandafter\def\csname cvn@g0.appraisal_P3_hop_records_complete\endcsname{5{,}559}
\expandafter\def\csname cvd@g0.appraisal_P3_hop_records_complete\endcsname{5{,}559}
\expandafter\def\csname cv@g0.appraisal_P3_valid_negatives\endcsname{5{,}559}
\expandafter\def\csname cvn@g0.appraisal_P3_valid_negatives\endcsname{5{,}559}
\expandafter\def\csname cvd@g0.appraisal_P3_valid_negatives\endcsname{5{,}559}
\expandafter\def\csname cv@g0.appraisal_P4a+A_hop_records_complete\endcsname{5{,}559}
\expandafter\def\csname cvn@g0.appraisal_P4a+A_hop_records_complete\endcsname{5{,}559}
\expandafter\def\csname cvd@g0.appraisal_P4a+A_hop_records_complete\endcsname{5{,}559}
\expandafter\def\csname cv@g0.appraisal_P4a+A_valid_negatives\endcsname{5{,}559}
\expandafter\def\csname cvn@g0.appraisal_P4a+A_valid_negatives\endcsname{5{,}559}
\expandafter\def\csname cvd@g0.appraisal_P4a+A_valid_negatives\endcsname{5{,}559}
\expandafter\def\csname cv@g0.appraisal_P4a_clipped_samples\endcsname{16}
\expandafter\def\csname cv@g0.appraisal_P4a_hop_records_complete\endcsname{5{,}559}
\expandafter\def\csname cvn@g0.appraisal_P4a_hop_records_complete\endcsname{5{,}559}
\expandafter\def\csname cvd@g0.appraisal_P4a_hop_records_complete\endcsname{5{,}559}
\expandafter\def\csname cv@g0.appraisal_P4a_valid_negatives\endcsname{5{,}559}
\expandafter\def\csname cvn@g0.appraisal_P4a_valid_negatives\endcsname{5{,}559}
\expandafter\def\csname cvd@g0.appraisal_P4a_valid_negatives\endcsname{5{,}559}
\expandafter\def\csname cv@g0.appraisal_P5_clipped_samples\endcsname{0}
\expandafter\def\csname cv@g0.appraisal_P5_hop_records_complete\endcsname{5{,}559}
\expandafter\def\csname cvn@g0.appraisal_P5_hop_records_complete\endcsname{5{,}559}
\expandafter\def\csname cvd@g0.appraisal_P5_hop_records_complete\endcsname{5{,}559}
\expandafter\def\csname cv@g0.appraisal_P5_valid_negatives\endcsname{5{,}559}
\expandafter\def\csname cvn@g0.appraisal_P5_valid_negatives\endcsname{5{,}559}
\expandafter\def\csname cvd@g0.appraisal_P5_valid_negatives\endcsname{5{,}559}
\expandafter\def\csname cv@g0.appraisal_R-NT_hop_records_complete\endcsname{5{,}559}
\expandafter\def\csname cvn@g0.appraisal_R-NT_hop_records_complete\endcsname{5{,}559}
\expandafter\def\csname cvd@g0.appraisal_R-NT_hop_records_complete\endcsname{5{,}559}
\expandafter\def\csname cv@g0.appraisal_R-NT_valid_negatives\endcsname{5{,}558}
\expandafter\def\csname cvn@g0.appraisal_R-NT_valid_negatives\endcsname{5{,}558}
\expandafter\def\csname cvd@g0.appraisal_R-NT_valid_negatives\endcsname{5{,}559}
\expandafter\def\csname cv@g0.appraisal_levelled_actlev_median_dBov\endcsname{-26}
\expandafter\def\csname cv@g0.appraisal_levelled_flagged_saturation\endcsname{30}
\expandafter\def\csname cvn@g0.appraisal_levelled_flagged_saturation\endcsname{30}
\expandafter\def\csname cvd@g0.appraisal_levelled_flagged_saturation\endcsname{5{,}559}
\expandafter\def\csname cv@g0.appraisal_levelled_ok\endcsname{5{,}559}
\expandafter\def\csname cvn@g0.appraisal_levelled_ok\endcsname{5{,}559}
\expandafter\def\csname cvd@g0.appraisal_levelled_ok\endcsname{5{,}559}
\expandafter\def\csname cv@g0.appraisal_negative_cells_processed_without_error\endcsname{88{,}944}
\expandafter\def\csname cvn@g0.appraisal_negative_cells_processed_without_error\endcsname{88{,}944}
\expandafter\def\csname cvd@g0.appraisal_negative_cells_processed_without_error\endcsname{88{,}944}
\expandafter\def\csname cv@g0.appraisal_negatives\endcsname{5{,}559}
\expandafter\def\csname cv@g0.appraisal_positive_speakers\endcsname{73}
\expandafter\def\csname cv@g0.appraisal_positives\endcsname{300}
\expandafter\def\csname cv@g0.appraisal_wavmark_negatives\endcsname{1{,}000}
\expandafter\def\csname cv@g0.calibration_A_lag_gain_comp_snr_C0_vs_C0A_median_db\endcsname{24.6}
\expandafter\def\csname cv@g0.calibration_C0+A_hop_records_complete\endcsname{5{,}567}
\expandafter\def\csname cvn@g0.calibration_C0+A_hop_records_complete\endcsname{5{,}567}
\expandafter\def\csname cvd@g0.calibration_C0+A_hop_records_complete\endcsname{5{,}567}
\expandafter\def\csname cv@g0.calibration_C0+A_valid_negatives\endcsname{5{,}567}
\expandafter\def\csname cvn@g0.calibration_C0+A_valid_negatives\endcsname{5{,}567}
\expandafter\def\csname cvd@g0.calibration_C0+A_valid_negatives\endcsname{5{,}567}
\expandafter\def\csname cv@g0.calibration_C0A_differs_from_C0\endcsname{5{,}567}
\expandafter\def\csname cvn@g0.calibration_C0A_differs_from_C0\endcsname{5{,}567}
\expandafter\def\csname cvd@g0.calibration_C0A_differs_from_C0\endcsname{5{,}567}
\expandafter\def\csname cv@g0.calibration_C0_clipped_samples\endcsname{0}
\expandafter\def\csname cv@g0.calibration_C0_hop_records_complete\endcsname{5{,}567}
\expandafter\def\csname cvn@g0.calibration_C0_hop_records_complete\endcsname{5{,}567}
\expandafter\def\csname cvd@g0.calibration_C0_hop_records_complete\endcsname{5{,}567}
\expandafter\def\csname cv@g0.calibration_C0_identity_within_1LSB\endcsname{5{,}567}
\expandafter\def\csname cvn@g0.calibration_C0_identity_within_1LSB\endcsname{5{,}567}
\expandafter\def\csname cvd@g0.calibration_C0_identity_within_1LSB\endcsname{5{,}567}
\expandafter\def\csname cv@g0.calibration_C0_valid_negatives\endcsname{5{,}567}
\expandafter\def\csname cvn@g0.calibration_C0_valid_negatives\endcsname{5{,}567}
\expandafter\def\csname cvd@g0.calibration_C0_valid_negatives\endcsname{5{,}567}
\expandafter\def\csname cv@g0.calibration_C1a_clipped_samples\endcsname{23}
\expandafter\def\csname cv@g0.calibration_C1a_hop_records_complete\endcsname{5{,}567}
\expandafter\def\csname cvn@g0.calibration_C1a_hop_records_complete\endcsname{5{,}567}
\expandafter\def\csname cvd@g0.calibration_C1a_hop_records_complete\endcsname{5{,}567}
\expandafter\def\csname cv@g0.calibration_C1a_valid_negatives\endcsname{5{,}567}
\expandafter\def\csname cvn@g0.calibration_C1a_valid_negatives\endcsname{5{,}567}
\expandafter\def\csname cvd@g0.calibration_C1a_valid_negatives\endcsname{5{,}567}
\expandafter\def\csname cv@g0.calibration_C1b+A_hop_records_complete\endcsname{5{,}567}
\expandafter\def\csname cvn@g0.calibration_C1b+A_hop_records_complete\endcsname{5{,}567}
\expandafter\def\csname cvd@g0.calibration_C1b+A_hop_records_complete\endcsname{5{,}567}
\expandafter\def\csname cv@g0.calibration_C1b+A_valid_negatives\endcsname{5{,}567}
\expandafter\def\csname cvn@g0.calibration_C1b+A_valid_negatives\endcsname{5{,}567}
\expandafter\def\csname cvd@g0.calibration_C1b+A_valid_negatives\endcsname{5{,}567}
\expandafter\def\csname cv@g0.calibration_C1b_clipped_samples\endcsname{9}
\expandafter\def\csname cv@g0.calibration_C1b_hop_records_complete\endcsname{5{,}567}
\expandafter\def\csname cvn@g0.calibration_C1b_hop_records_complete\endcsname{5{,}567}
\expandafter\def\csname cvd@g0.calibration_C1b_hop_records_complete\endcsname{5{,}567}
\expandafter\def\csname cv@g0.calibration_C1b_valid_negatives\endcsname{5{,}567}
\expandafter\def\csname cvn@g0.calibration_C1b_valid_negatives\endcsname{5{,}567}
\expandafter\def\csname cvd@g0.calibration_C1b_valid_negatives\endcsname{5{,}567}
\expandafter\def\csname cv@g0.calibration_O16_clipped_samples\endcsname{0}
\expandafter\def\csname cv@g0.calibration_O16_hop_records_complete\endcsname{5{,}567}
\expandafter\def\csname cvn@g0.calibration_O16_hop_records_complete\endcsname{5{,}567}
\expandafter\def\csname cvd@g0.calibration_O16_hop_records_complete\endcsname{5{,}567}
\expandafter\def\csname cv@g0.calibration_O16_valid_negatives\endcsname{5{,}567}
\expandafter\def\csname cvn@g0.calibration_O16_valid_negatives\endcsname{5{,}567}
\expandafter\def\csname cvd@g0.calibration_O16_valid_negatives\endcsname{5{,}567}
\expandafter\def\csname cv@g0.calibration_P1+A_hop_records_complete\endcsname{5{,}567}
\expandafter\def\csname cvn@g0.calibration_P1+A_hop_records_complete\endcsname{5{,}567}
\expandafter\def\csname cvd@g0.calibration_P1+A_hop_records_complete\endcsname{5{,}567}
\expandafter\def\csname cv@g0.calibration_P1+A_valid_negatives\endcsname{5{,}567}
\expandafter\def\csname cvn@g0.calibration_P1+A_valid_negatives\endcsname{5{,}567}
\expandafter\def\csname cvd@g0.calibration_P1+A_valid_negatives\endcsname{5{,}567}
\expandafter\def\csname cv@g0.calibration_P1_clipped_samples\endcsname{0}
\expandafter\def\csname cv@g0.calibration_P1_hop_records_complete\endcsname{5{,}567}
\expandafter\def\csname cvn@g0.calibration_P1_hop_records_complete\endcsname{5{,}567}
\expandafter\def\csname cvd@g0.calibration_P1_hop_records_complete\endcsname{5{,}567}
\expandafter\def\csname cv@g0.calibration_P1_valid_negatives\endcsname{5{,}567}
\expandafter\def\csname cvn@g0.calibration_P1_valid_negatives\endcsname{5{,}567}
\expandafter\def\csname cvd@g0.calibration_P1_valid_negatives\endcsname{5{,}567}
\expandafter\def\csname cv@g0.calibration_P2+A_hop_records_complete\endcsname{5{,}567}
\expandafter\def\csname cvn@g0.calibration_P2+A_hop_records_complete\endcsname{5{,}567}
\expandafter\def\csname cvd@g0.calibration_P2+A_hop_records_complete\endcsname{5{,}567}
\expandafter\def\csname cv@g0.calibration_P2+A_valid_negatives\endcsname{5{,}567}
\expandafter\def\csname cvn@g0.calibration_P2+A_valid_negatives\endcsname{5{,}567}
\expandafter\def\csname cvd@g0.calibration_P2+A_valid_negatives\endcsname{5{,}567}
\expandafter\def\csname cv@g0.calibration_P2_clipped_samples\endcsname{0}
\expandafter\def\csname cv@g0.calibration_P2_hop_records_complete\endcsname{5{,}567}
\expandafter\def\csname cvn@g0.calibration_P2_hop_records_complete\endcsname{5{,}567}
\expandafter\def\csname cvd@g0.calibration_P2_hop_records_complete\endcsname{5{,}567}
\expandafter\def\csname cv@g0.calibration_P2_valid_negatives\endcsname{5{,}567}
\expandafter\def\csname cvn@g0.calibration_P2_valid_negatives\endcsname{5{,}567}
\expandafter\def\csname cvd@g0.calibration_P2_valid_negatives\endcsname{5{,}567}
\expandafter\def\csname cv@g0.calibration_P3+A_hop_records_complete\endcsname{5{,}567}
\expandafter\def\csname cvn@g0.calibration_P3+A_hop_records_complete\endcsname{5{,}567}
\expandafter\def\csname cvd@g0.calibration_P3+A_hop_records_complete\endcsname{5{,}567}
\expandafter\def\csname cv@g0.calibration_P3+A_valid_negatives\endcsname{5{,}567}
\expandafter\def\csname cvn@g0.calibration_P3+A_valid_negatives\endcsname{5{,}567}
\expandafter\def\csname cvd@g0.calibration_P3+A_valid_negatives\endcsname{5{,}567}
\expandafter\def\csname cv@g0.calibration_P3_clipped_samples\endcsname{10}
\expandafter\def\csname cv@g0.calibration_P3_hop_records_complete\endcsname{5{,}567}
\expandafter\def\csname cvn@g0.calibration_P3_hop_records_complete\endcsname{5{,}567}
\expandafter\def\csname cvd@g0.calibration_P3_hop_records_complete\endcsname{5{,}567}
\expandafter\def\csname cv@g0.calibration_P3_valid_negatives\endcsname{5{,}567}
\expandafter\def\csname cvn@g0.calibration_P3_valid_negatives\endcsname{5{,}567}
\expandafter\def\csname cvd@g0.calibration_P3_valid_negatives\endcsname{5{,}567}
\expandafter\def\csname cv@g0.calibration_P4a+A_hop_records_complete\endcsname{5{,}567}
\expandafter\def\csname cvn@g0.calibration_P4a+A_hop_records_complete\endcsname{5{,}567}
\expandafter\def\csname cvd@g0.calibration_P4a+A_hop_records_complete\endcsname{5{,}567}
\expandafter\def\csname cv@g0.calibration_P4a+A_valid_negatives\endcsname{5{,}567}
\expandafter\def\csname cvn@g0.calibration_P4a+A_valid_negatives\endcsname{5{,}567}
\expandafter\def\csname cvd@g0.calibration_P4a+A_valid_negatives\endcsname{5{,}567}
\expandafter\def\csname cv@g0.calibration_P4a_clipped_samples\endcsname{10}
\expandafter\def\csname cv@g0.calibration_P4a_hop_records_complete\endcsname{5{,}567}
\expandafter\def\csname cvn@g0.calibration_P4a_hop_records_complete\endcsname{5{,}567}
\expandafter\def\csname cvd@g0.calibration_P4a_hop_records_complete\endcsname{5{,}567}
\expandafter\def\csname cv@g0.calibration_P4a_valid_negatives\endcsname{5{,}567}
\expandafter\def\csname cvn@g0.calibration_P4a_valid_negatives\endcsname{5{,}567}
\expandafter\def\csname cvd@g0.calibration_P4a_valid_negatives\endcsname{5{,}567}
\expandafter\def\csname cv@g0.calibration_P5_clipped_samples\endcsname{0}
\expandafter\def\csname cv@g0.calibration_P5_hop_records_complete\endcsname{5{,}567}
\expandafter\def\csname cvn@g0.calibration_P5_hop_records_complete\endcsname{5{,}567}
\expandafter\def\csname cvd@g0.calibration_P5_hop_records_complete\endcsname{5{,}567}
\expandafter\def\csname cv@g0.calibration_P5_valid_negatives\endcsname{5{,}567}
\expandafter\def\csname cvn@g0.calibration_P5_valid_negatives\endcsname{5{,}567}
\expandafter\def\csname cvd@g0.calibration_P5_valid_negatives\endcsname{5{,}567}
\expandafter\def\csname cv@g0.calibration_R-NT_hop_records_complete\endcsname{5{,}567}
\expandafter\def\csname cvn@g0.calibration_R-NT_hop_records_complete\endcsname{5{,}567}
\expandafter\def\csname cvd@g0.calibration_R-NT_hop_records_complete\endcsname{5{,}567}
\expandafter\def\csname cv@g0.calibration_R-NT_valid_negatives\endcsname{5{,}567}
\expandafter\def\csname cvn@g0.calibration_R-NT_valid_negatives\endcsname{5{,}567}
\expandafter\def\csname cvd@g0.calibration_R-NT_valid_negatives\endcsname{5{,}567}
\expandafter\def\csname cv@g0.calibration_levelled_actlev_median_dBov\endcsname{-26}
\expandafter\def\csname cv@g0.calibration_levelled_flagged_saturation\endcsname{7}
\expandafter\def\csname cvn@g0.calibration_levelled_flagged_saturation\endcsname{7}
\expandafter\def\csname cvd@g0.calibration_levelled_flagged_saturation\endcsname{5{,}567}
\expandafter\def\csname cv@g0.calibration_levelled_ok\endcsname{5{,}567}
\expandafter\def\csname cvn@g0.calibration_levelled_ok\endcsname{5{,}567}
\expandafter\def\csname cvd@g0.calibration_levelled_ok\endcsname{5{,}567}
\expandafter\def\csname cv@g0.calibration_negative_cells_processed_without_error\endcsname{89{,}072}
\expandafter\def\csname cvn@g0.calibration_negative_cells_processed_without_error\endcsname{89{,}072}
\expandafter\def\csname cvd@g0.calibration_negative_cells_processed_without_error\endcsname{89{,}072}
\expandafter\def\csname cv@g0.calibration_negatives\endcsname{5{,}567}
\expandafter\def\csname cv@g0.calibration_positive_speakers\endcsname{73}
\expandafter\def\csname cv@g0.calibration_positives\endcsname{300}
\expandafter\def\csname cv@g0.calibration_wavmark_negatives\endcsname{1{,}000}
\expandafter\def\csname cv@g0.chatterbox_clips_ok\endcsname{300}
\expandafter\def\csname cvn@g0.chatterbox_clips_ok\endcsname{300}
\expandafter\def\csname cvd@g0.chatterbox_clips_ok\endcsname{300}
\expandafter\def\csname cv@g0.chatterbox_default_perth_positive\endcsname{300}
\expandafter\def\csname cvn@g0.chatterbox_default_perth_positive\endcsname{300}
\expandafter\def\csname cvd@g0.chatterbox_default_perth_positive\endcsname{300}
\expandafter\def\csname cv@g0.chatterbox_pre_perth_negative\endcsname{298}
\expandafter\def\csname cvn@g0.chatterbox_pre_perth_negative\endcsname{298}
\expandafter\def\csname cvd@g0.chatterbox_pre_perth_negative\endcsname{300}
\expandafter\def\csname cv@g0.chatterbox_remark_reproduces_default\endcsname{300}
\expandafter\def\csname cvn@g0.chatterbox_remark_reproduces_default\endcsname{300}
\expandafter\def\csname cvd@g0.chatterbox_remark_reproduces_default\endcsname{300}
\expandafter\def\csname cv@g0.chatterbox_returned_equals_proxy\endcsname{300}
\expandafter\def\csname cvn@g0.chatterbox_returned_equals_proxy\endcsname{300}
\expandafter\def\csname cvd@g0.chatterbox_returned_equals_proxy\endcsname{300}
\expandafter\def\csname cv@g0.clean_TPR_audioseal_base_appraisal\endcsname{1}
\expandafter\def\csname cvn@g0.clean_TPR_audioseal_base_appraisal\endcsname{300}
\expandafter\def\csname cvd@g0.clean_TPR_audioseal_base_appraisal\endcsname{300}
\expandafter\def\csname cv@g0.clean_TPR_audioseal_base_calibration\endcsname{1}
\expandafter\def\csname cvn@g0.clean_TPR_audioseal_base_calibration\endcsname{300}
\expandafter\def\csname cvd@g0.clean_TPR_audioseal_base_calibration\endcsname{300}
\expandafter\def\csname cv@g0.clean_TPR_audioseal_streaming_appraisal\endcsname{1}
\expandafter\def\csname cvn@g0.clean_TPR_audioseal_streaming_appraisal\endcsname{300}
\expandafter\def\csname cvd@g0.clean_TPR_audioseal_streaming_appraisal\endcsname{300}
\expandafter\def\csname cv@g0.clean_TPR_audioseal_streaming_calibration\endcsname{1}
\expandafter\def\csname cvn@g0.clean_TPR_audioseal_streaming_calibration\endcsname{300}
\expandafter\def\csname cvd@g0.clean_TPR_audioseal_streaming_calibration\endcsname{300}
\expandafter\def\csname cv@g0.clean_TPR_aware_appraisal\endcsname{1}
\expandafter\def\csname cvn@g0.clean_TPR_aware_appraisal\endcsname{300}
\expandafter\def\csname cvd@g0.clean_TPR_aware_appraisal\endcsname{300}
\expandafter\def\csname cv@g0.clean_TPR_aware_calibration\endcsname{1}
\expandafter\def\csname cvn@g0.clean_TPR_aware_calibration\endcsname{300}
\expandafter\def\csname cvd@g0.clean_TPR_aware_calibration\endcsname{300}
\expandafter\def\csname cv@g0.clean_TPR_craw_appraisal\endcsname{1}
\expandafter\def\csname cvn@g0.clean_TPR_craw_appraisal\endcsname{300}
\expandafter\def\csname cvd@g0.clean_TPR_craw_appraisal\endcsname{300}
\expandafter\def\csname cv@g0.clean_TPR_craw_calibration\endcsname{1}
\expandafter\def\csname cvn@g0.clean_TPR_craw_calibration\endcsname{300}
\expandafter\def\csname cvd@g0.clean_TPR_craw_calibration\endcsname{300}
\expandafter\def\csname cv@g0.clean_TPR_perth_appraisal\endcsname{0.997}
\expandafter\def\csname cvn@g0.clean_TPR_perth_appraisal\endcsname{299}
\expandafter\def\csname cvd@g0.clean_TPR_perth_appraisal\endcsname{300}
\expandafter\def\csname cv@g0.clean_TPR_perth_calibration\endcsname{1}
\expandafter\def\csname cvn@g0.clean_TPR_perth_calibration\endcsname{300}
\expandafter\def\csname cvd@g0.clean_TPR_perth_calibration\endcsname{300}
\expandafter\def\csname cv@g0.clean_TPR_silentcipher44_appraisal\endcsname{0.897}
\expandafter\def\csname cvn@g0.clean_TPR_silentcipher44_appraisal\endcsname{269}
\expandafter\def\csname cvd@g0.clean_TPR_silentcipher44_appraisal\endcsname{300}
\expandafter\def\csname cv@g0.clean_TPR_silentcipher44_calibration\endcsname{0.92}
\expandafter\def\csname cvn@g0.clean_TPR_silentcipher44_calibration\endcsname{276}
\expandafter\def\csname cvd@g0.clean_TPR_silentcipher44_calibration\endcsname{300}
\expandafter\def\csname cv@g0.clean_TPR_timbre_appraisal\endcsname{1}
\expandafter\def\csname cvn@g0.clean_TPR_timbre_appraisal\endcsname{300}
\expandafter\def\csname cvd@g0.clean_TPR_timbre_appraisal\endcsname{300}
\expandafter\def\csname cv@g0.clean_TPR_timbre_calibration\endcsname{1}
\expandafter\def\csname cvn@g0.clean_TPR_timbre_calibration\endcsname{300}
\expandafter\def\csname cvd@g0.clean_TPR_timbre_calibration\endcsname{300}
\expandafter\def\csname cv@g0.clean_TPR_wavmark_appraisal\endcsname{1}
\expandafter\def\csname cvn@g0.clean_TPR_wavmark_appraisal\endcsname{300}
\expandafter\def\csname cvd@g0.clean_TPR_wavmark_appraisal\endcsname{300}
\expandafter\def\csname cv@g0.clean_TPR_wavmark_calibration\endcsname{1}
\expandafter\def\csname cvn@g0.clean_TPR_wavmark_calibration\endcsname{300}
\expandafter\def\csname cvd@g0.clean_TPR_wavmark_calibration\endcsname{300}
\expandafter\def\csname cv@g0.conformance_amrnb_26074_dtx_vad1\endcsname{22/22}
\expandafter\def\csname cvn@g0.conformance_amrnb_26074_dtx_vad1\endcsname{22}
\expandafter\def\csname cvd@g0.conformance_amrnb_26074_dtx_vad1\endcsname{22}
\expandafter\def\csname cv@g0.conformance_amrnb_26074_mode_switching\endcsname{2/2}
\expandafter\def\csname cvn@g0.conformance_amrnb_26074_mode_switching\endcsname{2}
\expandafter\def\csname cvd@g0.conformance_amrnb_26074_mode_switching\endcsname{2}
\expandafter\def\csname cv@g0.conformance_amrnb_26074_speech_all_modes\endcsname{344/352}
\expandafter\def\csname cvn@g0.conformance_amrnb_26074_speech_all_modes\endcsname{344}
\expandafter\def\csname cvd@g0.conformance_amrnb_26074_speech_all_modes\endcsname{352}
\expandafter\def\csname cv@g0.conformance_amrnb_26074_speech_with_reference_output\endcsname{344/344}
\expandafter\def\csname cvn@g0.conformance_amrnb_26074_speech_with_reference_output\endcsname{344}
\expandafter\def\csname cvd@g0.conformance_amrnb_26074_speech_with_reference_output\endcsname{344}
\expandafter\def\csname cv@g0.conformance_amrwb_26174_dtx\endcsname{26/26}
\expandafter\def\csname cvn@g0.conformance_amrwb_26174_dtx\endcsname{26}
\expandafter\def\csname cvd@g0.conformance_amrwb_26174_dtx\endcsname{26}
\expandafter\def\csname cv@g0.conformance_amrwb_26174_mode_switching\endcsname{2/2}
\expandafter\def\csname cvn@g0.conformance_amrwb_26174_mode_switching\endcsname{2}
\expandafter\def\csname cvd@g0.conformance_amrwb_26174_mode_switching\endcsname{2}
\expandafter\def\csname cv@g0.conformance_amrwb_26174_speech_all_modes\endcsname{414/414}
\expandafter\def\csname cvn@g0.conformance_amrwb_26174_speech_all_modes\endcsname{414}
\expandafter\def\csname cvd@g0.conformance_amrwb_26174_speech_all_modes\endcsname{414}
\expandafter\def\csname cv@g0.conformance_bcg729_CNGdecoder\endcsname{6/6}
\expandafter\def\csname cvn@g0.conformance_bcg729_CNGdecoder\endcsname{6}
\expandafter\def\csname cvd@g0.conformance_bcg729_CNGdecoder\endcsname{6}
\expandafter\def\csname cv@g0.conformance_bcg729_decoder\endcsname{10/10}
\expandafter\def\csname cvn@g0.conformance_bcg729_decoder\endcsname{10}
\expandafter\def\csname cvd@g0.conformance_bcg729_decoder\endcsname{10}
\expandafter\def\csname cv@g0.conformance_bcg729_encoder\endcsname{7/7}
\expandafter\def\csname cvn@g0.conformance_bcg729_encoder\endcsname{7}
\expandafter\def\csname cvd@g0.conformance_bcg729_encoder\endcsname{7}
\expandafter\def\csname cv@g0.conformance_driver_checks\endcsname{53/53}
\expandafter\def\csname cvn@g0.conformance_driver_checks\endcsname{53}
\expandafter\def\csname cvd@g0.conformance_driver_checks\endcsname{53}
\expandafter\def\csname cv@g0.conformance_evs_26444_Readme_AMRWB_IO_dec.txt\endcsname{1590/1590}
\expandafter\def\csname cvn@g0.conformance_evs_26444_Readme_AMRWB_IO_dec.txt\endcsname{1{,}590}
\expandafter\def\csname cvd@g0.conformance_evs_26444_Readme_AMRWB_IO_dec.txt\endcsname{1{,}590}
\expandafter\def\csname cv@g0.conformance_evs_26444_Readme_AMRWB_IO_enc.txt\endcsname{530/530}
\expandafter\def\csname cvn@g0.conformance_evs_26444_Readme_AMRWB_IO_enc.txt\endcsname{530}
\expandafter\def\csname cvd@g0.conformance_evs_26444_Readme_AMRWB_IO_enc.txt\endcsname{530}
\expandafter\def\csname cv@g0.conformance_evs_26444_Readme_EVS_dec.txt\endcsname{979/979}
\expandafter\def\csname cvn@g0.conformance_evs_26444_Readme_EVS_dec.txt\endcsname{979}
\expandafter\def\csname cvd@g0.conformance_evs_26444_Readme_EVS_dec.txt\endcsname{979}
\expandafter\def\csname cv@g0.conformance_evs_26444_Readme_EVS_enc.txt\endcsname{288/288}
\expandafter\def\csname cvn@g0.conformance_evs_26444_Readme_EVS_enc.txt\endcsname{288}
\expandafter\def\csname cvd@g0.conformance_evs_26444_Readme_EVS_enc.txt\endcsname{288}
\expandafter\def\csname cv@g0.conformance_evs_26444_Readme_JBM_dec.txt\endcsname{202/202}
\expandafter\def\csname cvn@g0.conformance_evs_26444_Readme_JBM_dec.txt\endcsname{202}
\expandafter\def\csname cvd@g0.conformance_evs_26444_Readme_JBM_dec.txt\endcsname{202}
\expandafter\def\csname cv@g0.conformance_evs_26444_all\endcsname{3589/3589}
\expandafter\def\csname cvn@g0.conformance_evs_26444_all\endcsname{3{,}589}
\expandafter\def\csname cvd@g0.conformance_evs_26444_all\endcsname{3{,}589}
\expandafter\def\csname cv@g0.conformance_evs_26444_required_13200_b10_all_bands\endcsname{42/42}
\expandafter\def\csname cvn@g0.conformance_evs_26444_required_13200_b10_all_bands\endcsname{42}
\expandafter\def\csname cvd@g0.conformance_evs_26444_required_13200_b10_all_bands\endcsname{42}
\expandafter\def\csname cv@g0.conformance_evs_26444_required_13200_fer_all_bands\endcsname{42/42}
\expandafter\def\csname cvn@g0.conformance_evs_26444_required_13200_fer_all_bands\endcsname{42}
\expandafter\def\csname cvd@g0.conformance_evs_26444_required_13200_fer_all_bands\endcsname{42}
\expandafter\def\csname cv@g0.conformance_evs_26444_required_13200_jbm_all_bands\endcsname{60/60}
\expandafter\def\csname cvn@g0.conformance_evs_26444_required_13200_jbm_all_bands\endcsname{60}
\expandafter\def\csname cvd@g0.conformance_evs_26444_required_13200_jbm_all_bands\endcsname{60}
\expandafter\def\csname cv@g0.conformance_evs_26444_required_wb13200_decoder\endcsname{54/54}
\expandafter\def\csname cvn@g0.conformance_evs_26444_required_wb13200_decoder\endcsname{54}
\expandafter\def\csname cvd@g0.conformance_evs_26444_required_wb13200_decoder\endcsname{54}
\expandafter\def\csname cv@g0.conformance_evs_26444_required_wb13200_encoder\endcsname{18/18}
\expandafter\def\csname cvn@g0.conformance_evs_26444_required_wb13200_encoder\endcsname{18}
\expandafter\def\csname cvd@g0.conformance_evs_26444_required_wb13200_encoder\endcsname{18}
\expandafter\def\csname cv@g0.craw_cli_bits_equal\endcsname{3}
\expandafter\def\csname cvn@g0.craw_cli_bits_equal\endcsname{3}
\expandafter\def\csname cvd@g0.craw_cli_bits_equal\endcsname{3}
\expandafter\def\csname cv@g0.determinism_bitstream_sha_equal\endcsname{340}
\expandafter\def\csname cvn@g0.determinism_bitstream_sha_equal\endcsname{340}
\expandafter\def\csname cvd@g0.determinism_bitstream_sha_equal\endcsname{340}
\expandafter\def\csname cv@g0.determinism_output_sha_equal\endcsname{320}
\expandafter\def\csname cvn@g0.determinism_output_sha_equal\endcsname{320}
\expandafter\def\csname cvd@g0.determinism_output_sha_equal\endcsname{320}
\expandafter\def\csname cv@g0.driver_checks_pass\endcsname{53/53}
\expandafter\def\csname cvn@g0.driver_checks_pass\endcsname{53}
\expandafter\def\csname cvd@g0.driver_checks_pass\endcsname{53}
\expandafter\def\csname cv@g0.identity_variant_C0+A_max_abs_diff_lsb\endcsname{0}
\expandafter\def\csname cv@g0.identity_variant_C0_max_abs_diff_lsb\endcsname{0}
\expandafter\def\csname cv@g0.identity_variant_C1a_max_abs_diff_lsb\endcsname{23{,}974}
\expandafter\def\csname cv@g0.identity_variant_C1b+A_max_abs_diff_lsb\endcsname{23{,}974}
\expandafter\def\csname cv@g0.identity_variant_C1b_max_abs_diff_lsb\endcsname{23{,}974}
\expandafter\def\csname cv@g0.identity_variant_O16_max_abs_diff_lsb\endcsname{0}
\expandafter\def\csname cv@g0.identity_variant_P1+A_max_abs_diff_lsb\endcsname{0}
\expandafter\def\csname cv@g0.identity_variant_P1_max_abs_diff_lsb\endcsname{0}
\expandafter\def\csname cv@g0.identity_variant_P2+A_max_abs_diff_lsb\endcsname{0}
\expandafter\def\csname cv@g0.identity_variant_P2_max_abs_diff_lsb\endcsname{0}
\expandafter\def\csname cv@g0.identity_variant_P3+A_max_abs_diff_lsb\endcsname{23{,}974}
\expandafter\def\csname cv@g0.identity_variant_P3_max_abs_diff_lsb\endcsname{23{,}974}
\expandafter\def\csname cv@g0.identity_variant_P4a+A_max_abs_diff_lsb\endcsname{23{,}974}
\expandafter\def\csname cv@g0.identity_variant_P4a_max_abs_diff_lsb\endcsname{23{,}974}
\expandafter\def\csname cv@g0.identity_variant_P5_max_abs_diff_lsb\endcsname{0}
\expandafter\def\csname cv@g0.identity_variant_R-NT_max_abs_diff_lsb\endcsname{0}
\expandafter\def\csname cv@g0.silentcipher44_fix1_appraisal_embed_errors\endcsname{142}
\expandafter\def\csname cvn@g0.silentcipher44_fix1_appraisal_embed_errors\endcsname{142}
\expandafter\def\csname cvd@g0.silentcipher44_fix1_appraisal_embed_errors\endcsname{300}
\expandafter\def\csname cv@g0.silentcipher44_fix1_calibration_embed_errors\endcsname{127}
\expandafter\def\csname cvn@g0.silentcipher44_fix1_calibration_embed_errors\endcsname{127}
\expandafter\def\csname cvd@g0.silentcipher44_fix1_calibration_embed_errors\endcsname{300}
\expandafter\def\csname cv@g0.speaker_overlap_calibration_appraisal\endcsname{0}
\expandafter\def\csname cv@g0.utterances_dev-clean\endcsname{2{,}703}
\expandafter\def\csname cv@g0.utterances_dev-other\endcsname{2{,}864}
\expandafter\def\csname cv@g0.utterances_test-clean\endcsname{2{,}620}
\expandafter\def\csname cv@g0.utterances_test-other\endcsname{2{,}939}
\expandafter\def\csname cv@g1.FPR_ub95|audioseal_base|payload16|C0\endcsname{0.00113}
\expandafter\def\csname cvn@g1.FPR_ub95|audioseal_base|payload16|C0\endcsname{2}
\expandafter\def\csname cvd@g1.FPR_ub95|audioseal_base|payload16|C0\endcsname{5{,}559}
\expandafter\def\csname cv@g1.FPR_ub95|audioseal_base|payload16|P1\endcsname{0.000853}
\expandafter\def\csname cvn@g1.FPR_ub95|audioseal_base|payload16|P1\endcsname{1}
\expandafter\def\csname cvd@g1.FPR_ub95|audioseal_base|payload16|P1\endcsname{5{,}559}
\expandafter\def\csname cv@g1.FPR_ub95|audioseal_base|payload16|P1+A\endcsname{0.00139}
\expandafter\def\csname cvn@g1.FPR_ub95|audioseal_base|payload16|P1+A\endcsname{3}
\expandafter\def\csname cvd@g1.FPR_ub95|audioseal_base|payload16|P1+A\endcsname{5{,}559}
\expandafter\def\csname cv@g1.FPR_ub95|audioseal_base|payload16|P2\endcsname{0.000853}
\expandafter\def\csname cvn@g1.FPR_ub95|audioseal_base|payload16|P2\endcsname{1}
\expandafter\def\csname cvd@g1.FPR_ub95|audioseal_base|payload16|P2\endcsname{5{,}559}
\expandafter\def\csname cv@g1.FPR_ub95|audioseal_base|payload16|P2+A\endcsname{0.00165}
\expandafter\def\csname cvn@g1.FPR_ub95|audioseal_base|payload16|P2+A\endcsname{4}
\expandafter\def\csname cvd@g1.FPR_ub95|audioseal_base|payload16|P2+A\endcsname{5{,}559}
\expandafter\def\csname cv@g1.FPR_ub95|audioseal_base|payload16|P3\endcsname{0.00282}
\expandafter\def\csname cvn@g1.FPR_ub95|audioseal_base|payload16|P3\endcsname{9}
\expandafter\def\csname cvd@g1.FPR_ub95|audioseal_base|payload16|P3\endcsname{5{,}559}
\expandafter\def\csname cv@g1.FPR_ub95|audioseal_base|payload16|P3+A\endcsname{0.000539}
\expandafter\def\csname cvn@g1.FPR_ub95|audioseal_base|payload16|P3+A\endcsname{0}
\expandafter\def\csname cvd@g1.FPR_ub95|audioseal_base|payload16|P3+A\endcsname{5{,}559}
\expandafter\def\csname cv@g1.FPR_ub95|audioseal_base|payload16|P4a\endcsname{0.000853}
\expandafter\def\csname cvn@g1.FPR_ub95|audioseal_base|payload16|P4a\endcsname{1}
\expandafter\def\csname cvd@g1.FPR_ub95|audioseal_base|payload16|P4a\endcsname{5{,}559}
\expandafter\def\csname cv@g1.FPR_ub95|audioseal_base|payload16|P4a+A\endcsname{0.000853}
\expandafter\def\csname cvn@g1.FPR_ub95|audioseal_base|payload16|P4a+A\endcsname{1}
\expandafter\def\csname cvd@g1.FPR_ub95|audioseal_base|payload16|P4a+A\endcsname{5{,}559}
\expandafter\def\csname cv@g1.FPR_ub95|audioseal_base|presence|C0\endcsname{0.00213}
\expandafter\def\csname cvn@g1.FPR_ub95|audioseal_base|presence|C0\endcsname{6}
\expandafter\def\csname cvd@g1.FPR_ub95|audioseal_base|presence|C0\endcsname{5{,}559}
\expandafter\def\csname cv@g1.FPR_ub95|audioseal_base|presence|P1\endcsname{0.000853}
\expandafter\def\csname cvn@g1.FPR_ub95|audioseal_base|presence|P1\endcsname{1}
\expandafter\def\csname cvd@g1.FPR_ub95|audioseal_base|presence|P1\endcsname{5{,}559}
\expandafter\def\csname cv@g1.FPR_ub95|audioseal_base|presence|P1+A\endcsname{0.00327}
\expandafter\def\csname cvn@g1.FPR_ub95|audioseal_base|presence|P1+A\endcsname{11}
\expandafter\def\csname cvd@g1.FPR_ub95|audioseal_base|presence|P1+A\endcsname{5{,}559}
\expandafter\def\csname cv@g1.FPR_ub95|audioseal_base|presence|P2\endcsname{0.00113}
\expandafter\def\csname cvn@g1.FPR_ub95|audioseal_base|presence|P2\endcsname{2}
\expandafter\def\csname cvd@g1.FPR_ub95|audioseal_base|presence|P2\endcsname{5{,}559}
\expandafter\def\csname cv@g1.FPR_ub95|audioseal_base|presence|P2+A\endcsname{0.00139}
\expandafter\def\csname cvn@g1.FPR_ub95|audioseal_base|presence|P2+A\endcsname{3}
\expandafter\def\csname cvd@g1.FPR_ub95|audioseal_base|presence|P2+A\endcsname{5{,}559}
\expandafter\def\csname cv@g1.FPR_ub95|audioseal_base|presence|P3\endcsname{0.00113}
\expandafter\def\csname cvn@g1.FPR_ub95|audioseal_base|presence|P3\endcsname{2}
\expandafter\def\csname cvd@g1.FPR_ub95|audioseal_base|presence|P3\endcsname{5{,}559}
\expandafter\def\csname cv@g1.FPR_ub95|audioseal_base|presence|P3+A\endcsname{0.000853}
\expandafter\def\csname cvn@g1.FPR_ub95|audioseal_base|presence|P3+A\endcsname{1}
\expandafter\def\csname cvd@g1.FPR_ub95|audioseal_base|presence|P3+A\endcsname{5{,}559}
\expandafter\def\csname cv@g1.FPR_ub95|audioseal_base|presence|P4a\endcsname{0.000853}
\expandafter\def\csname cvn@g1.FPR_ub95|audioseal_base|presence|P4a\endcsname{1}
\expandafter\def\csname cvd@g1.FPR_ub95|audioseal_base|presence|P4a\endcsname{5{,}559}
\expandafter\def\csname cv@g1.FPR_ub95|audioseal_base|presence|P4a+A\endcsname{0.00139}
\expandafter\def\csname cvn@g1.FPR_ub95|audioseal_base|presence|P4a+A\endcsname{3}
\expandafter\def\csname cvd@g1.FPR_ub95|audioseal_base|presence|P4a+A\endcsname{5{,}559}
\expandafter\def\csname cv@g1.FPR_ub95|audioseal_streaming|payload16|C0\endcsname{0.000539}
\expandafter\def\csname cvn@g1.FPR_ub95|audioseal_streaming|payload16|C0\endcsname{0}
\expandafter\def\csname cvd@g1.FPR_ub95|audioseal_streaming|payload16|C0\endcsname{5{,}559}
\expandafter\def\csname cv@g1.FPR_ub95|audioseal_streaming|payload16|P1\endcsname{0.000853}
\expandafter\def\csname cvn@g1.FPR_ub95|audioseal_streaming|payload16|P1\endcsname{1}
\expandafter\def\csname cvd@g1.FPR_ub95|audioseal_streaming|payload16|P1\endcsname{5{,}559}
\expandafter\def\csname cv@g1.FPR_ub95|audioseal_streaming|payload16|P1+A\endcsname{0.000539}
\expandafter\def\csname cvn@g1.FPR_ub95|audioseal_streaming|payload16|P1+A\endcsname{0}
\expandafter\def\csname cvd@g1.FPR_ub95|audioseal_streaming|payload16|P1+A\endcsname{5{,}559}
\expandafter\def\csname cv@g1.FPR_ub95|audioseal_streaming|payload16|P2\endcsname{0.000539}
\expandafter\def\csname cvn@g1.FPR_ub95|audioseal_streaming|payload16|P2\endcsname{0}
\expandafter\def\csname cvd@g1.FPR_ub95|audioseal_streaming|payload16|P2\endcsname{5{,}559}
\expandafter\def\csname cv@g1.FPR_ub95|audioseal_streaming|payload16|P2+A\endcsname{0.000853}
\expandafter\def\csname cvn@g1.FPR_ub95|audioseal_streaming|payload16|P2+A\endcsname{1}
\expandafter\def\csname cvd@g1.FPR_ub95|audioseal_streaming|payload16|P2+A\endcsname{5{,}559}
\expandafter\def\csname cv@g1.FPR_ub95|audioseal_streaming|payload16|P3\endcsname{0.00139}
\expandafter\def\csname cvn@g1.FPR_ub95|audioseal_streaming|payload16|P3\endcsname{3}
\expandafter\def\csname cvd@g1.FPR_ub95|audioseal_streaming|payload16|P3\endcsname{5{,}559}
\expandafter\def\csname cv@g1.FPR_ub95|audioseal_streaming|payload16|P3+A\endcsname{0.00139}
\expandafter\def\csname cvn@g1.FPR_ub95|audioseal_streaming|payload16|P3+A\endcsname{3}
\expandafter\def\csname cvd@g1.FPR_ub95|audioseal_streaming|payload16|P3+A\endcsname{5{,}559}
\expandafter\def\csname cv@g1.FPR_ub95|audioseal_streaming|payload16|P4a\endcsname{0.00139}
\expandafter\def\csname cvn@g1.FPR_ub95|audioseal_streaming|payload16|P4a\endcsname{3}
\expandafter\def\csname cvd@g1.FPR_ub95|audioseal_streaming|payload16|P4a\endcsname{5{,}559}
\expandafter\def\csname cv@g1.FPR_ub95|audioseal_streaming|payload16|P4a+A\endcsname{0.00113}
\expandafter\def\csname cvn@g1.FPR_ub95|audioseal_streaming|payload16|P4a+A\endcsname{2}
\expandafter\def\csname cvd@g1.FPR_ub95|audioseal_streaming|payload16|P4a+A\endcsname{5{,}559}
\expandafter\def\csname cv@g1.FPR_ub95|audioseal_streaming|presence|C0\endcsname{0.00139}
\expandafter\def\csname cvn@g1.FPR_ub95|audioseal_streaming|presence|C0\endcsname{3}
\expandafter\def\csname cvd@g1.FPR_ub95|audioseal_streaming|presence|C0\endcsname{5{,}559}
\expandafter\def\csname cv@g1.FPR_ub95|audioseal_streaming|presence|P1\endcsname{0.00189}
\expandafter\def\csname cvn@g1.FPR_ub95|audioseal_streaming|presence|P1\endcsname{5}
\expandafter\def\csname cvd@g1.FPR_ub95|audioseal_streaming|presence|P1\endcsname{5{,}559}
\expandafter\def\csname cv@g1.FPR_ub95|audioseal_streaming|presence|P1+A\endcsname{0.0026}
\expandafter\def\csname cvn@g1.FPR_ub95|audioseal_streaming|presence|P1+A\endcsname{8}
\expandafter\def\csname cvd@g1.FPR_ub95|audioseal_streaming|presence|P1+A\endcsname{5{,}559}
\expandafter\def\csname cv@g1.FPR_ub95|audioseal_streaming|presence|P2\endcsname{0.000853}
\expandafter\def\csname cvn@g1.FPR_ub95|audioseal_streaming|presence|P2\endcsname{1}
\expandafter\def\csname cvd@g1.FPR_ub95|audioseal_streaming|presence|P2\endcsname{5{,}559}
\expandafter\def\csname cv@g1.FPR_ub95|audioseal_streaming|presence|P2+A\endcsname{0.00458}
\expandafter\def\csname cvn@g1.FPR_ub95|audioseal_streaming|presence|P2+A\endcsname{17}
\expandafter\def\csname cvd@g1.FPR_ub95|audioseal_streaming|presence|P2+A\endcsname{5{,}559}
\expandafter\def\csname cv@g1.FPR_ub95|audioseal_streaming|presence|P3\endcsname{0.00165}
\expandafter\def\csname cvn@g1.FPR_ub95|audioseal_streaming|presence|P3\endcsname{4}
\expandafter\def\csname cvd@g1.FPR_ub95|audioseal_streaming|presence|P3\endcsname{5{,}559}
\expandafter\def\csname cv@g1.FPR_ub95|audioseal_streaming|presence|P3+A\endcsname{0.000539}
\expandafter\def\csname cvn@g1.FPR_ub95|audioseal_streaming|presence|P3+A\endcsname{0}
\expandafter\def\csname cvd@g1.FPR_ub95|audioseal_streaming|presence|P3+A\endcsname{5{,}559}
\expandafter\def\csname cv@g1.FPR_ub95|audioseal_streaming|presence|P4a\endcsname{0.00113}
\expandafter\def\csname cvn@g1.FPR_ub95|audioseal_streaming|presence|P4a\endcsname{2}
\expandafter\def\csname cvd@g1.FPR_ub95|audioseal_streaming|presence|P4a\endcsname{5{,}559}
\expandafter\def\csname cv@g1.FPR_ub95|audioseal_streaming|presence|P4a+A\endcsname{0.000853}
\expandafter\def\csname cvn@g1.FPR_ub95|audioseal_streaming|presence|P4a+A\endcsname{1}
\expandafter\def\csname cvd@g1.FPR_ub95|audioseal_streaming|presence|P4a+A\endcsname{5{,}559}
\expandafter\def\csname cv@g1.FPR_ub95|aware|payload20|C0\endcsname{0.000539}
\expandafter\def\csname cvn@g1.FPR_ub95|aware|payload20|C0\endcsname{0}
\expandafter\def\csname cvd@g1.FPR_ub95|aware|payload20|C0\endcsname{5{,}559}
\expandafter\def\csname cv@g1.FPR_ub95|aware|payload20|P1\endcsname{0.000853}
\expandafter\def\csname cvn@g1.FPR_ub95|aware|payload20|P1\endcsname{1}
\expandafter\def\csname cvd@g1.FPR_ub95|aware|payload20|P1\endcsname{5{,}559}
\expandafter\def\csname cv@g1.FPR_ub95|aware|payload20|P1+A\endcsname{0.000539}
\expandafter\def\csname cvn@g1.FPR_ub95|aware|payload20|P1+A\endcsname{0}
\expandafter\def\csname cvd@g1.FPR_ub95|aware|payload20|P1+A\endcsname{5{,}559}
\expandafter\def\csname cv@g1.FPR_ub95|aware|payload20|P2\endcsname{0.00113}
\expandafter\def\csname cvn@g1.FPR_ub95|aware|payload20|P2\endcsname{2}
\expandafter\def\csname cvd@g1.FPR_ub95|aware|payload20|P2\endcsname{5{,}559}
\expandafter\def\csname cv@g1.FPR_ub95|aware|payload20|P2+A\endcsname{0.000853}
\expandafter\def\csname cvn@g1.FPR_ub95|aware|payload20|P2+A\endcsname{1}
\expandafter\def\csname cvd@g1.FPR_ub95|aware|payload20|P2+A\endcsname{5{,}559}
\expandafter\def\csname cv@g1.FPR_ub95|aware|payload20|P3\endcsname{0.00236}
\expandafter\def\csname cvn@g1.FPR_ub95|aware|payload20|P3\endcsname{7}
\expandafter\def\csname cvd@g1.FPR_ub95|aware|payload20|P3\endcsname{5{,}559}
\expandafter\def\csname cv@g1.FPR_ub95|aware|payload20|P3+A\endcsname{0.000853}
\expandafter\def\csname cvn@g1.FPR_ub95|aware|payload20|P3+A\endcsname{1}
\expandafter\def\csname cvd@g1.FPR_ub95|aware|payload20|P3+A\endcsname{5{,}559}
\expandafter\def\csname cv@g1.FPR_ub95|aware|payload20|P4a\endcsname{0.00165}
\expandafter\def\csname cvn@g1.FPR_ub95|aware|payload20|P4a\endcsname{4}
\expandafter\def\csname cvd@g1.FPR_ub95|aware|payload20|P4a\endcsname{5{,}559}
\expandafter\def\csname cv@g1.FPR_ub95|aware|payload20|P4a+A\endcsname{0.00113}
\expandafter\def\csname cvn@g1.FPR_ub95|aware|payload20|P4a+A\endcsname{2}
\expandafter\def\csname cvd@g1.FPR_ub95|aware|payload20|P4a+A\endcsname{5{,}559}
\expandafter\def\csname cv@g1.FPR_ub95|aware|presence|C0\endcsname{0.00327}
\expandafter\def\csname cvn@g1.FPR_ub95|aware|presence|C0\endcsname{11}
\expandafter\def\csname cvd@g1.FPR_ub95|aware|presence|C0\endcsname{5{,}559}
\expandafter\def\csname cv@g1.FPR_ub95|aware|presence|P1\endcsname{0.00458}
\expandafter\def\csname cvn@g1.FPR_ub95|aware|presence|P1\endcsname{17}
\expandafter\def\csname cvd@g1.FPR_ub95|aware|presence|P1\endcsname{5{,}559}
\expandafter\def\csname cv@g1.FPR_ub95|aware|presence|P1+A\endcsname{0.00189}
\expandafter\def\csname cvn@g1.FPR_ub95|aware|presence|P1+A\endcsname{5}
\expandafter\def\csname cvd@g1.FPR_ub95|aware|presence|P1+A\endcsname{5{,}559}
\expandafter\def\csname cv@g1.FPR_ub95|aware|presence|P2\endcsname{0.00236}
\expandafter\def\csname cvn@g1.FPR_ub95|aware|presence|P2\endcsname{7}
\expandafter\def\csname cvd@g1.FPR_ub95|aware|presence|P2\endcsname{5{,}559}
\expandafter\def\csname cv@g1.FPR_ub95|aware|presence|P2+A\endcsname{0.00236}
\expandafter\def\csname cvn@g1.FPR_ub95|aware|presence|P2+A\endcsname{7}
\expandafter\def\csname cvd@g1.FPR_ub95|aware|presence|P2+A\endcsname{5{,}559}
\expandafter\def\csname cv@g1.FPR_ub95|aware|presence|P3\endcsname{0.00165}
\expandafter\def\csname cvn@g1.FPR_ub95|aware|presence|P3\endcsname{4}
\expandafter\def\csname cvd@g1.FPR_ub95|aware|presence|P3\endcsname{5{,}559}
\expandafter\def\csname cv@g1.FPR_ub95|aware|presence|P3+A\endcsname{0.00189}
\expandafter\def\csname cvn@g1.FPR_ub95|aware|presence|P3+A\endcsname{5}
\expandafter\def\csname cvd@g1.FPR_ub95|aware|presence|P3+A\endcsname{5{,}559}
\expandafter\def\csname cv@g1.FPR_ub95|aware|presence|P4a\endcsname{0.00139}
\expandafter\def\csname cvn@g1.FPR_ub95|aware|presence|P4a\endcsname{3}
\expandafter\def\csname cvd@g1.FPR_ub95|aware|presence|P4a\endcsname{5{,}559}
\expandafter\def\csname cv@g1.FPR_ub95|aware|presence|P4a+A\endcsname{0.00113}
\expandafter\def\csname cvn@g1.FPR_ub95|aware|presence|P4a+A\endcsname{2}
\expandafter\def\csname cvd@g1.FPR_ub95|aware|presence|P4a+A\endcsname{5{,}559}
\expandafter\def\csname cv@g1.FPR_ub95|craw|payload10|C0\endcsname{0.000539}
\expandafter\def\csname cvn@g1.FPR_ub95|craw|payload10|C0\endcsname{0}
\expandafter\def\csname cvd@g1.FPR_ub95|craw|payload10|C0\endcsname{5{,}559}
\expandafter\def\csname cv@g1.FPR_ub95|craw|payload10|P1\endcsname{0.00213}
\expandafter\def\csname cvn@g1.FPR_ub95|craw|payload10|P1\endcsname{6}
\expandafter\def\csname cvd@g1.FPR_ub95|craw|payload10|P1\endcsname{5{,}559}
\expandafter\def\csname cv@g1.FPR_ub95|craw|payload10|P1+A\endcsname{0.000539}
\expandafter\def\csname cvn@g1.FPR_ub95|craw|payload10|P1+A\endcsname{0}
\expandafter\def\csname cvd@g1.FPR_ub95|craw|payload10|P1+A\endcsname{5{,}559}
\expandafter\def\csname cv@g1.FPR_ub95|craw|payload10|P2\endcsname{0.000539}
\expandafter\def\csname cvn@g1.FPR_ub95|craw|payload10|P2\endcsname{0}
\expandafter\def\csname cvd@g1.FPR_ub95|craw|payload10|P2\endcsname{5{,}559}
\expandafter\def\csname cv@g1.FPR_ub95|craw|payload10|P2+A\endcsname{0.000853}
\expandafter\def\csname cvn@g1.FPR_ub95|craw|payload10|P2+A\endcsname{1}
\expandafter\def\csname cvd@g1.FPR_ub95|craw|payload10|P2+A\endcsname{5{,}559}
\expandafter\def\csname cv@g1.FPR_ub95|craw|payload10|P3\endcsname{0.000539}
\expandafter\def\csname cvn@g1.FPR_ub95|craw|payload10|P3\endcsname{0}
\expandafter\def\csname cvd@g1.FPR_ub95|craw|payload10|P3\endcsname{5{,}559}
\expandafter\def\csname cv@g1.FPR_ub95|craw|payload10|P3+A\endcsname{0.000539}
\expandafter\def\csname cvn@g1.FPR_ub95|craw|payload10|P3+A\endcsname{0}
\expandafter\def\csname cvd@g1.FPR_ub95|craw|payload10|P3+A\endcsname{5{,}559}
\expandafter\def\csname cv@g1.FPR_ub95|craw|payload10|P4a\endcsname{0.00305}
\expandafter\def\csname cvn@g1.FPR_ub95|craw|payload10|P4a\endcsname{10}
\expandafter\def\csname cvd@g1.FPR_ub95|craw|payload10|P4a\endcsname{5{,}559}
\expandafter\def\csname cv@g1.FPR_ub95|craw|payload10|P4a+A\endcsname{0.00213}
\expandafter\def\csname cvn@g1.FPR_ub95|craw|payload10|P4a+A\endcsname{6}
\expandafter\def\csname cvd@g1.FPR_ub95|craw|payload10|P4a+A\endcsname{5{,}559}
\expandafter\def\csname cv@g1.FPR_ub95|perth|presence|C0\endcsname{0.00648}
\expandafter\def\csname cvn@g1.FPR_ub95|perth|presence|C0\endcsname{26}
\expandafter\def\csname cvd@g1.FPR_ub95|perth|presence|C0\endcsname{5{,}559}
\expandafter\def\csname cv@g1.FPR_ub95|perth|presence|P1\endcsname{0.000539}
\expandafter\def\csname cvn@g1.FPR_ub95|perth|presence|P1\endcsname{0}
\expandafter\def\csname cvd@g1.FPR_ub95|perth|presence|P1\endcsname{5{,}559}
\expandafter\def\csname cv@g1.FPR_ub95|perth|presence|P1+A\endcsname{0.000853}
\expandafter\def\csname cvn@g1.FPR_ub95|perth|presence|P1+A\endcsname{1}
\expandafter\def\csname cvd@g1.FPR_ub95|perth|presence|P1+A\endcsname{5{,}559}
\expandafter\def\csname cv@g1.FPR_ub95|perth|presence|P2\endcsname{0.00236}
\expandafter\def\csname cvn@g1.FPR_ub95|perth|presence|P2\endcsname{7}
\expandafter\def\csname cvd@g1.FPR_ub95|perth|presence|P2\endcsname{5{,}559}
\expandafter\def\csname cv@g1.FPR_ub95|perth|presence|P2+A\endcsname{0.00165}
\expandafter\def\csname cvn@g1.FPR_ub95|perth|presence|P2+A\endcsname{4}
\expandafter\def\csname cvd@g1.FPR_ub95|perth|presence|P2+A\endcsname{5{,}559}
\expandafter\def\csname cv@g1.FPR_ub95|perth|presence|P3\endcsname{0.00189}
\expandafter\def\csname cvn@g1.FPR_ub95|perth|presence|P3\endcsname{5}
\expandafter\def\csname cvd@g1.FPR_ub95|perth|presence|P3\endcsname{5{,}559}
\expandafter\def\csname cv@g1.FPR_ub95|perth|presence|P3+A\endcsname{0.000853}
\expandafter\def\csname cvn@g1.FPR_ub95|perth|presence|P3+A\endcsname{1}
\expandafter\def\csname cvd@g1.FPR_ub95|perth|presence|P3+A\endcsname{5{,}559}
\expandafter\def\csname cv@g1.FPR_ub95|perth|presence|P4a\endcsname{0.000539}
\expandafter\def\csname cvn@g1.FPR_ub95|perth|presence|P4a\endcsname{0}
\expandafter\def\csname cvd@g1.FPR_ub95|perth|presence|P4a\endcsname{5{,}559}
\expandafter\def\csname cv@g1.FPR_ub95|perth|presence|P4a+A\endcsname{0.00113}
\expandafter\def\csname cvn@g1.FPR_ub95|perth|presence|P4a+A\endcsname{2}
\expandafter\def\csname cvd@g1.FPR_ub95|perth|presence|P4a+A\endcsname{5{,}559}
\expandafter\def\csname cv@g1.FPR_ub95|timbre|payload10|C0\endcsname{0.00236}
\expandafter\def\csname cvn@g1.FPR_ub95|timbre|payload10|C0\endcsname{7}
\expandafter\def\csname cvd@g1.FPR_ub95|timbre|payload10|C0\endcsname{5{,}559}
\expandafter\def\csname cv@g1.FPR_ub95|timbre|payload10|P1\endcsname{0.0026}
\expandafter\def\csname cvn@g1.FPR_ub95|timbre|payload10|P1\endcsname{8}
\expandafter\def\csname cvd@g1.FPR_ub95|timbre|payload10|P1\endcsname{5{,}559}
\expandafter\def\csname cv@g1.FPR_ub95|timbre|payload10|P1+A\endcsname{0.00165}
\expandafter\def\csname cvn@g1.FPR_ub95|timbre|payload10|P1+A\endcsname{4}
\expandafter\def\csname cvd@g1.FPR_ub95|timbre|payload10|P1+A\endcsname{5{,}559}
\expandafter\def\csname cv@g1.FPR_ub95|timbre|payload10|P2\endcsname{0.000539}
\expandafter\def\csname cvn@g1.FPR_ub95|timbre|payload10|P2\endcsname{0}
\expandafter\def\csname cvd@g1.FPR_ub95|timbre|payload10|P2\endcsname{5{,}559}
\expandafter\def\csname cv@g1.FPR_ub95|timbre|payload10|P2+A\endcsname{0.00165}
\expandafter\def\csname cvn@g1.FPR_ub95|timbre|payload10|P2+A\endcsname{4}
\expandafter\def\csname cvd@g1.FPR_ub95|timbre|payload10|P2+A\endcsname{5{,}559}
\expandafter\def\csname cv@g1.FPR_ub95|timbre|payload10|P3\endcsname{0.00213}
\expandafter\def\csname cvn@g1.FPR_ub95|timbre|payload10|P3\endcsname{6}
\expandafter\def\csname cvd@g1.FPR_ub95|timbre|payload10|P3\endcsname{5{,}559}
\expandafter\def\csname cv@g1.FPR_ub95|timbre|payload10|P3+A\endcsname{0.00189}
\expandafter\def\csname cvn@g1.FPR_ub95|timbre|payload10|P3+A\endcsname{5}
\expandafter\def\csname cvd@g1.FPR_ub95|timbre|payload10|P3+A\endcsname{5{,}559}
\expandafter\def\csname cv@g1.FPR_ub95|timbre|payload10|P4a\endcsname{0.00213}
\expandafter\def\csname cvn@g1.FPR_ub95|timbre|payload10|P4a\endcsname{6}
\expandafter\def\csname cvd@g1.FPR_ub95|timbre|payload10|P4a\endcsname{5{,}559}
\expandafter\def\csname cv@g1.FPR_ub95|timbre|payload10|P4a+A\endcsname{0.00139}
\expandafter\def\csname cvn@g1.FPR_ub95|timbre|payload10|P4a+A\endcsname{3}
\expandafter\def\csname cvd@g1.FPR_ub95|timbre|payload10|P4a+A\endcsname{5{,}559}
\expandafter\def\csname cv@g1.FPR_ub95|wavmark|payload16|C0\endcsname{0.00299}
\expandafter\def\csname cvn@g1.FPR_ub95|wavmark|payload16|C0\endcsname{0}
\expandafter\def\csname cvd@g1.FPR_ub95|wavmark|payload16|C0\endcsname{1{,}000}
\expandafter\def\csname cv@g1.FPR_ub95|wavmark|payload16|P1\endcsname{0.00299}
\expandafter\def\csname cvn@g1.FPR_ub95|wavmark|payload16|P1\endcsname{0}
\expandafter\def\csname cvd@g1.FPR_ub95|wavmark|payload16|P1\endcsname{1{,}000}
\expandafter\def\csname cv@g1.FPR_ub95|wavmark|payload16|P1+A\endcsname{0.00299}
\expandafter\def\csname cvn@g1.FPR_ub95|wavmark|payload16|P1+A\endcsname{0}
\expandafter\def\csname cvd@g1.FPR_ub95|wavmark|payload16|P1+A\endcsname{1{,}000}
\expandafter\def\csname cv@g1.FPR_ub95|wavmark|payload16|P2\endcsname{0.00299}
\expandafter\def\csname cvn@g1.FPR_ub95|wavmark|payload16|P2\endcsname{0}
\expandafter\def\csname cvd@g1.FPR_ub95|wavmark|payload16|P2\endcsname{1{,}000}
\expandafter\def\csname cv@g1.FPR_ub95|wavmark|payload16|P2+A\endcsname{0.00299}
\expandafter\def\csname cvn@g1.FPR_ub95|wavmark|payload16|P2+A\endcsname{0}
\expandafter\def\csname cvd@g1.FPR_ub95|wavmark|payload16|P2+A\endcsname{1{,}000}
\expandafter\def\csname cv@g1.FPR_ub95|wavmark|payload16|P3\endcsname{0.00299}
\expandafter\def\csname cvn@g1.FPR_ub95|wavmark|payload16|P3\endcsname{0}
\expandafter\def\csname cvd@g1.FPR_ub95|wavmark|payload16|P3\endcsname{1{,}000}
\expandafter\def\csname cv@g1.FPR_ub95|wavmark|payload16|P3+A\endcsname{0.00299}
\expandafter\def\csname cvn@g1.FPR_ub95|wavmark|payload16|P3+A\endcsname{0}
\expandafter\def\csname cvd@g1.FPR_ub95|wavmark|payload16|P3+A\endcsname{1{,}000}
\expandafter\def\csname cv@g1.FPR_ub95|wavmark|payload16|P4a\endcsname{0.00299}
\expandafter\def\csname cvn@g1.FPR_ub95|wavmark|payload16|P4a\endcsname{0}
\expandafter\def\csname cvd@g1.FPR_ub95|wavmark|payload16|P4a\endcsname{1{,}000}
\expandafter\def\csname cv@g1.FPR_ub95|wavmark|payload16|P4a+A\endcsname{0.00299}
\expandafter\def\csname cvn@g1.FPR_ub95|wavmark|payload16|P4a+A\endcsname{0}
\expandafter\def\csname cvd@g1.FPR_ub95|wavmark|payload16|P4a+A\endcsname{1{,}000}
\expandafter\def\csname cv@g1.TPR_calibrated|audioseal_base_a0.5|payload16|C0|appraisal\endcsname{0.97}
\expandafter\def\csname cvlo@g1.TPR_calibrated|audioseal_base_a0.5|payload16|C0|appraisal\endcsname{94.7}
\expandafter\def\csname cvhi@g1.TPR_calibrated|audioseal_base_a0.5|payload16|C0|appraisal\endcsname{98.7}
\expandafter\def\csname cvn@g1.TPR_calibrated|audioseal_base_a0.5|payload16|C0|appraisal\endcsname{291}
\expandafter\def\csname cvd@g1.TPR_calibrated|audioseal_base_a0.5|payload16|C0|appraisal\endcsname{300}
\expandafter\def\csname cv@g1.TPR_calibrated|audioseal_base_a0.5|payload16|C0|calibration\endcsname{0.977}
\expandafter\def\csname cvlo@g1.TPR_calibrated|audioseal_base_a0.5|payload16|C0|calibration\endcsname{95.6}
\expandafter\def\csname cvhi@g1.TPR_calibrated|audioseal_base_a0.5|payload16|C0|calibration\endcsname{99.3}
\expandafter\def\csname cvn@g1.TPR_calibrated|audioseal_base_a0.5|payload16|C0|calibration\endcsname{293}
\expandafter\def\csname cvd@g1.TPR_calibrated|audioseal_base_a0.5|payload16|C0|calibration\endcsname{300}
\expandafter\def\csname cv@g1.TPR_calibrated|audioseal_base_a0.5|payload16|P1+A|appraisal\endcsname{0}
\expandafter\def\csname cvlo@g1.TPR_calibrated|audioseal_base_a0.5|payload16|P1+A|appraisal\endcsname{0.0}
\expandafter\def\csname cvhi@g1.TPR_calibrated|audioseal_base_a0.5|payload16|P1+A|appraisal\endcsname{0.0}
\expandafter\def\csname cvn@g1.TPR_calibrated|audioseal_base_a0.5|payload16|P1+A|appraisal\endcsname{0}
\expandafter\def\csname cvd@g1.TPR_calibrated|audioseal_base_a0.5|payload16|P1+A|appraisal\endcsname{300}
\expandafter\def\csname cv@g1.TPR_calibrated|audioseal_base_a0.5|payload16|P1+A|calibration\endcsname{0}
\expandafter\def\csname cvlo@g1.TPR_calibrated|audioseal_base_a0.5|payload16|P1+A|calibration\endcsname{0.0}
\expandafter\def\csname cvhi@g1.TPR_calibrated|audioseal_base_a0.5|payload16|P1+A|calibration\endcsname{0.0}
\expandafter\def\csname cvn@g1.TPR_calibrated|audioseal_base_a0.5|payload16|P1+A|calibration\endcsname{0}
\expandafter\def\csname cvd@g1.TPR_calibrated|audioseal_base_a0.5|payload16|P1+A|calibration\endcsname{300}
\expandafter\def\csname cv@g1.TPR_calibrated|audioseal_base_a0.5|payload16|P1|appraisal\endcsname{0}
\expandafter\def\csname cvlo@g1.TPR_calibrated|audioseal_base_a0.5|payload16|P1|appraisal\endcsname{0.0}
\expandafter\def\csname cvhi@g1.TPR_calibrated|audioseal_base_a0.5|payload16|P1|appraisal\endcsname{0.0}
\expandafter\def\csname cvn@g1.TPR_calibrated|audioseal_base_a0.5|payload16|P1|appraisal\endcsname{0}
\expandafter\def\csname cvd@g1.TPR_calibrated|audioseal_base_a0.5|payload16|P1|appraisal\endcsname{300}
\expandafter\def\csname cv@g1.TPR_calibrated|audioseal_base_a0.5|payload16|P1|calibration\endcsname{0}
\expandafter\def\csname cvlo@g1.TPR_calibrated|audioseal_base_a0.5|payload16|P1|calibration\endcsname{0.0}
\expandafter\def\csname cvhi@g1.TPR_calibrated|audioseal_base_a0.5|payload16|P1|calibration\endcsname{0.0}
\expandafter\def\csname cvn@g1.TPR_calibrated|audioseal_base_a0.5|payload16|P1|calibration\endcsname{0}
\expandafter\def\csname cvd@g1.TPR_calibrated|audioseal_base_a0.5|payload16|P1|calibration\endcsname{300}
\expandafter\def\csname cv@g1.TPR_calibrated|audioseal_base_a0.5|payload16|P2+A|appraisal\endcsname{0}
\expandafter\def\csname cvlo@g1.TPR_calibrated|audioseal_base_a0.5|payload16|P2+A|appraisal\endcsname{0.0}
\expandafter\def\csname cvhi@g1.TPR_calibrated|audioseal_base_a0.5|payload16|P2+A|appraisal\endcsname{0.0}
\expandafter\def\csname cvn@g1.TPR_calibrated|audioseal_base_a0.5|payload16|P2+A|appraisal\endcsname{0}
\expandafter\def\csname cvd@g1.TPR_calibrated|audioseal_base_a0.5|payload16|P2+A|appraisal\endcsname{300}
\expandafter\def\csname cv@g1.TPR_calibrated|audioseal_base_a0.5|payload16|P2+A|calibration\endcsname{0}
\expandafter\def\csname cvlo@g1.TPR_calibrated|audioseal_base_a0.5|payload16|P2+A|calibration\endcsname{0.0}
\expandafter\def\csname cvhi@g1.TPR_calibrated|audioseal_base_a0.5|payload16|P2+A|calibration\endcsname{0.0}
\expandafter\def\csname cvn@g1.TPR_calibrated|audioseal_base_a0.5|payload16|P2+A|calibration\endcsname{0}
\expandafter\def\csname cvd@g1.TPR_calibrated|audioseal_base_a0.5|payload16|P2+A|calibration\endcsname{300}
\expandafter\def\csname cv@g1.TPR_calibrated|audioseal_base_a0.5|payload16|P2|appraisal\endcsname{0.18}
\expandafter\def\csname cvlo@g1.TPR_calibrated|audioseal_base_a0.5|payload16|P2|appraisal\endcsname{12.8}
\expandafter\def\csname cvhi@g1.TPR_calibrated|audioseal_base_a0.5|payload16|P2|appraisal\endcsname{23.7}
\expandafter\def\csname cvn@g1.TPR_calibrated|audioseal_base_a0.5|payload16|P2|appraisal\endcsname{54}
\expandafter\def\csname cvd@g1.TPR_calibrated|audioseal_base_a0.5|payload16|P2|appraisal\endcsname{300}
\expandafter\def\csname cv@g1.TPR_calibrated|audioseal_base_a0.5|payload16|P2|calibration\endcsname{0.21}
\expandafter\def\csname cvlo@g1.TPR_calibrated|audioseal_base_a0.5|payload16|P2|calibration\endcsname{15.3}
\expandafter\def\csname cvhi@g1.TPR_calibrated|audioseal_base_a0.5|payload16|P2|calibration\endcsname{27.2}
\expandafter\def\csname cvn@g1.TPR_calibrated|audioseal_base_a0.5|payload16|P2|calibration\endcsname{63}
\expandafter\def\csname cvd@g1.TPR_calibrated|audioseal_base_a0.5|payload16|P2|calibration\endcsname{300}
\expandafter\def\csname cv@g1.TPR_calibrated|audioseal_base_a0.5|payload16|P3+A|appraisal\endcsname{0}
\expandafter\def\csname cvlo@g1.TPR_calibrated|audioseal_base_a0.5|payload16|P3+A|appraisal\endcsname{0.0}
\expandafter\def\csname cvhi@g1.TPR_calibrated|audioseal_base_a0.5|payload16|P3+A|appraisal\endcsname{0.0}
\expandafter\def\csname cvn@g1.TPR_calibrated|audioseal_base_a0.5|payload16|P3+A|appraisal\endcsname{0}
\expandafter\def\csname cvd@g1.TPR_calibrated|audioseal_base_a0.5|payload16|P3+A|appraisal\endcsname{300}
\expandafter\def\csname cv@g1.TPR_calibrated|audioseal_base_a0.5|payload16|P3+A|calibration\endcsname{0}
\expandafter\def\csname cvlo@g1.TPR_calibrated|audioseal_base_a0.5|payload16|P3+A|calibration\endcsname{0.0}
\expandafter\def\csname cvhi@g1.TPR_calibrated|audioseal_base_a0.5|payload16|P3+A|calibration\endcsname{0.0}
\expandafter\def\csname cvn@g1.TPR_calibrated|audioseal_base_a0.5|payload16|P3+A|calibration\endcsname{0}
\expandafter\def\csname cvd@g1.TPR_calibrated|audioseal_base_a0.5|payload16|P3+A|calibration\endcsname{300}
\expandafter\def\csname cv@g1.TPR_calibrated|audioseal_base_a0.5|payload16|P3|appraisal\endcsname{0}
\expandafter\def\csname cvlo@g1.TPR_calibrated|audioseal_base_a0.5|payload16|P3|appraisal\endcsname{0.0}
\expandafter\def\csname cvhi@g1.TPR_calibrated|audioseal_base_a0.5|payload16|P3|appraisal\endcsname{0.0}
\expandafter\def\csname cvn@g1.TPR_calibrated|audioseal_base_a0.5|payload16|P3|appraisal\endcsname{0}
\expandafter\def\csname cvd@g1.TPR_calibrated|audioseal_base_a0.5|payload16|P3|appraisal\endcsname{300}
\expandafter\def\csname cv@g1.TPR_calibrated|audioseal_base_a0.5|payload16|P3|calibration\endcsname{0}
\expandafter\def\csname cvlo@g1.TPR_calibrated|audioseal_base_a0.5|payload16|P3|calibration\endcsname{0.0}
\expandafter\def\csname cvhi@g1.TPR_calibrated|audioseal_base_a0.5|payload16|P3|calibration\endcsname{0.0}
\expandafter\def\csname cvn@g1.TPR_calibrated|audioseal_base_a0.5|payload16|P3|calibration\endcsname{0}
\expandafter\def\csname cvd@g1.TPR_calibrated|audioseal_base_a0.5|payload16|P3|calibration\endcsname{300}
\expandafter\def\csname cv@g1.TPR_calibrated|audioseal_base_a0.5|payload16|P4a+A|appraisal\endcsname{0}
\expandafter\def\csname cvlo@g1.TPR_calibrated|audioseal_base_a0.5|payload16|P4a+A|appraisal\endcsname{0.0}
\expandafter\def\csname cvhi@g1.TPR_calibrated|audioseal_base_a0.5|payload16|P4a+A|appraisal\endcsname{0.0}
\expandafter\def\csname cvn@g1.TPR_calibrated|audioseal_base_a0.5|payload16|P4a+A|appraisal\endcsname{0}
\expandafter\def\csname cvd@g1.TPR_calibrated|audioseal_base_a0.5|payload16|P4a+A|appraisal\endcsname{300}
\expandafter\def\csname cv@g1.TPR_calibrated|audioseal_base_a0.5|payload16|P4a+A|calibration\endcsname{0}
\expandafter\def\csname cvlo@g1.TPR_calibrated|audioseal_base_a0.5|payload16|P4a+A|calibration\endcsname{0.0}
\expandafter\def\csname cvhi@g1.TPR_calibrated|audioseal_base_a0.5|payload16|P4a+A|calibration\endcsname{0.0}
\expandafter\def\csname cvn@g1.TPR_calibrated|audioseal_base_a0.5|payload16|P4a+A|calibration\endcsname{0}
\expandafter\def\csname cvd@g1.TPR_calibrated|audioseal_base_a0.5|payload16|P4a+A|calibration\endcsname{300}
\expandafter\def\csname cv@g1.TPR_calibrated|audioseal_base_a0.5|payload16|P4a|appraisal\endcsname{0}
\expandafter\def\csname cvlo@g1.TPR_calibrated|audioseal_base_a0.5|payload16|P4a|appraisal\endcsname{0.0}
\expandafter\def\csname cvhi@g1.TPR_calibrated|audioseal_base_a0.5|payload16|P4a|appraisal\endcsname{0.0}
\expandafter\def\csname cvn@g1.TPR_calibrated|audioseal_base_a0.5|payload16|P4a|appraisal\endcsname{0}
\expandafter\def\csname cvd@g1.TPR_calibrated|audioseal_base_a0.5|payload16|P4a|appraisal\endcsname{300}
\expandafter\def\csname cv@g1.TPR_calibrated|audioseal_base_a0.5|payload16|P4a|calibration\endcsname{0}
\expandafter\def\csname cvlo@g1.TPR_calibrated|audioseal_base_a0.5|payload16|P4a|calibration\endcsname{0.0}
\expandafter\def\csname cvhi@g1.TPR_calibrated|audioseal_base_a0.5|payload16|P4a|calibration\endcsname{0.0}
\expandafter\def\csname cvn@g1.TPR_calibrated|audioseal_base_a0.5|payload16|P4a|calibration\endcsname{0}
\expandafter\def\csname cvd@g1.TPR_calibrated|audioseal_base_a0.5|payload16|P4a|calibration\endcsname{300}
\expandafter\def\csname cv@g1.TPR_calibrated|audioseal_base_a0.5|presence|C0|appraisal\endcsname{1}
\expandafter\def\csname cvlo@g1.TPR_calibrated|audioseal_base_a0.5|presence|C0|appraisal\endcsname{100.0}
\expandafter\def\csname cvhi@g1.TPR_calibrated|audioseal_base_a0.5|presence|C0|appraisal\endcsname{100.0}
\expandafter\def\csname cvn@g1.TPR_calibrated|audioseal_base_a0.5|presence|C0|appraisal\endcsname{300}
\expandafter\def\csname cvd@g1.TPR_calibrated|audioseal_base_a0.5|presence|C0|appraisal\endcsname{300}
\expandafter\def\csname cv@g1.TPR_calibrated|audioseal_base_a0.5|presence|C0|calibration\endcsname{1}
\expandafter\def\csname cvlo@g1.TPR_calibrated|audioseal_base_a0.5|presence|C0|calibration\endcsname{100.0}
\expandafter\def\csname cvhi@g1.TPR_calibrated|audioseal_base_a0.5|presence|C0|calibration\endcsname{100.0}
\expandafter\def\csname cvn@g1.TPR_calibrated|audioseal_base_a0.5|presence|C0|calibration\endcsname{300}
\expandafter\def\csname cvd@g1.TPR_calibrated|audioseal_base_a0.5|presence|C0|calibration\endcsname{300}
\expandafter\def\csname cv@g1.TPR_calibrated|audioseal_base_a0.5|presence|P1+A|appraisal\endcsname{0.0033}
\expandafter\def\csname cvlo@g1.TPR_calibrated|audioseal_base_a0.5|presence|P1+A|appraisal\endcsname{0.0}
\expandafter\def\csname cvhi@g1.TPR_calibrated|audioseal_base_a0.5|presence|P1+A|appraisal\endcsname{1.0}
\expandafter\def\csname cvn@g1.TPR_calibrated|audioseal_base_a0.5|presence|P1+A|appraisal\endcsname{1}
\expandafter\def\csname cvd@g1.TPR_calibrated|audioseal_base_a0.5|presence|P1+A|appraisal\endcsname{300}
\expandafter\def\csname cv@g1.TPR_calibrated|audioseal_base_a0.5|presence|P1+A|calibration\endcsname{0.0067}
\expandafter\def\csname cvlo@g1.TPR_calibrated|audioseal_base_a0.5|presence|P1+A|calibration\endcsname{0.0}
\expandafter\def\csname cvhi@g1.TPR_calibrated|audioseal_base_a0.5|presence|P1+A|calibration\endcsname{2.0}
\expandafter\def\csname cvn@g1.TPR_calibrated|audioseal_base_a0.5|presence|P1+A|calibration\endcsname{2}
\expandafter\def\csname cvd@g1.TPR_calibrated|audioseal_base_a0.5|presence|P1+A|calibration\endcsname{300}
\expandafter\def\csname cv@g1.TPR_calibrated|audioseal_base_a0.5|presence|P1|appraisal\endcsname{0.0267}
\expandafter\def\csname cvlo@g1.TPR_calibrated|audioseal_base_a0.5|presence|P1|appraisal\endcsname{0.7}
\expandafter\def\csname cvhi@g1.TPR_calibrated|audioseal_base_a0.5|presence|P1|appraisal\endcsname{5.1}
\expandafter\def\csname cvn@g1.TPR_calibrated|audioseal_base_a0.5|presence|P1|appraisal\endcsname{8}
\expandafter\def\csname cvd@g1.TPR_calibrated|audioseal_base_a0.5|presence|P1|appraisal\endcsname{300}
\expandafter\def\csname cv@g1.TPR_calibrated|audioseal_base_a0.5|presence|P1|calibration\endcsname{0.0133}
\expandafter\def\csname cvlo@g1.TPR_calibrated|audioseal_base_a0.5|presence|P1|calibration\endcsname{0.3}
\expandafter\def\csname cvhi@g1.TPR_calibrated|audioseal_base_a0.5|presence|P1|calibration\endcsname{2.7}
\expandafter\def\csname cvn@g1.TPR_calibrated|audioseal_base_a0.5|presence|P1|calibration\endcsname{4}
\expandafter\def\csname cvd@g1.TPR_calibrated|audioseal_base_a0.5|presence|P1|calibration\endcsname{300}
\expandafter\def\csname cv@g1.TPR_calibrated|audioseal_base_a0.5|presence|P2+A|appraisal\endcsname{0.0033}
\expandafter\def\csname cvlo@g1.TPR_calibrated|audioseal_base_a0.5|presence|P2+A|appraisal\endcsname{0.0}
\expandafter\def\csname cvhi@g1.TPR_calibrated|audioseal_base_a0.5|presence|P2+A|appraisal\endcsname{1.0}
\expandafter\def\csname cvn@g1.TPR_calibrated|audioseal_base_a0.5|presence|P2+A|appraisal\endcsname{1}
\expandafter\def\csname cvd@g1.TPR_calibrated|audioseal_base_a0.5|presence|P2+A|appraisal\endcsname{300}
\expandafter\def\csname cv@g1.TPR_calibrated|audioseal_base_a0.5|presence|P2+A|calibration\endcsname{0}
\expandafter\def\csname cvlo@g1.TPR_calibrated|audioseal_base_a0.5|presence|P2+A|calibration\endcsname{0.0}
\expandafter\def\csname cvhi@g1.TPR_calibrated|audioseal_base_a0.5|presence|P2+A|calibration\endcsname{0.0}
\expandafter\def\csname cvn@g1.TPR_calibrated|audioseal_base_a0.5|presence|P2+A|calibration\endcsname{0}
\expandafter\def\csname cvd@g1.TPR_calibrated|audioseal_base_a0.5|presence|P2+A|calibration\endcsname{300}
\expandafter\def\csname cv@g1.TPR_calibrated|audioseal_base_a0.5|presence|P2|appraisal\endcsname{0.24}
\expandafter\def\csname cvlo@g1.TPR_calibrated|audioseal_base_a0.5|presence|P2|appraisal\endcsname{17.3}
\expandafter\def\csname cvhi@g1.TPR_calibrated|audioseal_base_a0.5|presence|P2|appraisal\endcsname{31.5}
\expandafter\def\csname cvn@g1.TPR_calibrated|audioseal_base_a0.5|presence|P2|appraisal\endcsname{72}
\expandafter\def\csname cvd@g1.TPR_calibrated|audioseal_base_a0.5|presence|P2|appraisal\endcsname{300}
\expandafter\def\csname cv@g1.TPR_calibrated|audioseal_base_a0.5|presence|P2|calibration\endcsname{0.28}
\expandafter\def\csname cvlo@g1.TPR_calibrated|audioseal_base_a0.5|presence|P2|calibration\endcsname{21.3}
\expandafter\def\csname cvhi@g1.TPR_calibrated|audioseal_base_a0.5|presence|P2|calibration\endcsname{35.2}
\expandafter\def\csname cvn@g1.TPR_calibrated|audioseal_base_a0.5|presence|P2|calibration\endcsname{84}
\expandafter\def\csname cvd@g1.TPR_calibrated|audioseal_base_a0.5|presence|P2|calibration\endcsname{300}
\expandafter\def\csname cv@g1.TPR_calibrated|audioseal_base_a0.5|presence|P3+A|appraisal\endcsname{0}
\expandafter\def\csname cvlo@g1.TPR_calibrated|audioseal_base_a0.5|presence|P3+A|appraisal\endcsname{0.0}
\expandafter\def\csname cvhi@g1.TPR_calibrated|audioseal_base_a0.5|presence|P3+A|appraisal\endcsname{0.0}
\expandafter\def\csname cvn@g1.TPR_calibrated|audioseal_base_a0.5|presence|P3+A|appraisal\endcsname{0}
\expandafter\def\csname cvd@g1.TPR_calibrated|audioseal_base_a0.5|presence|P3+A|appraisal\endcsname{300}
\expandafter\def\csname cv@g1.TPR_calibrated|audioseal_base_a0.5|presence|P3+A|calibration\endcsname{0.0067}
\expandafter\def\csname cvlo@g1.TPR_calibrated|audioseal_base_a0.5|presence|P3+A|calibration\endcsname{0.0}
\expandafter\def\csname cvhi@g1.TPR_calibrated|audioseal_base_a0.5|presence|P3+A|calibration\endcsname{1.7}
\expandafter\def\csname cvn@g1.TPR_calibrated|audioseal_base_a0.5|presence|P3+A|calibration\endcsname{2}
\expandafter\def\csname cvd@g1.TPR_calibrated|audioseal_base_a0.5|presence|P3+A|calibration\endcsname{300}
\expandafter\def\csname cv@g1.TPR_calibrated|audioseal_base_a0.5|presence|P3|appraisal\endcsname{0}
\expandafter\def\csname cvlo@g1.TPR_calibrated|audioseal_base_a0.5|presence|P3|appraisal\endcsname{0.0}
\expandafter\def\csname cvhi@g1.TPR_calibrated|audioseal_base_a0.5|presence|P3|appraisal\endcsname{0.0}
\expandafter\def\csname cvn@g1.TPR_calibrated|audioseal_base_a0.5|presence|P3|appraisal\endcsname{0}
\expandafter\def\csname cvd@g1.TPR_calibrated|audioseal_base_a0.5|presence|P3|appraisal\endcsname{300}
\expandafter\def\csname cv@g1.TPR_calibrated|audioseal_base_a0.5|presence|P3|calibration\endcsname{0.0033}
\expandafter\def\csname cvlo@g1.TPR_calibrated|audioseal_base_a0.5|presence|P3|calibration\endcsname{0.0}
\expandafter\def\csname cvhi@g1.TPR_calibrated|audioseal_base_a0.5|presence|P3|calibration\endcsname{1.0}
\expandafter\def\csname cvn@g1.TPR_calibrated|audioseal_base_a0.5|presence|P3|calibration\endcsname{1}
\expandafter\def\csname cvd@g1.TPR_calibrated|audioseal_base_a0.5|presence|P3|calibration\endcsname{300}
\expandafter\def\csname cv@g1.TPR_calibrated|audioseal_base_a0.5|presence|P4a+A|appraisal\endcsname{0}
\expandafter\def\csname cvlo@g1.TPR_calibrated|audioseal_base_a0.5|presence|P4a+A|appraisal\endcsname{0.0}
\expandafter\def\csname cvhi@g1.TPR_calibrated|audioseal_base_a0.5|presence|P4a+A|appraisal\endcsname{0.0}
\expandafter\def\csname cvn@g1.TPR_calibrated|audioseal_base_a0.5|presence|P4a+A|appraisal\endcsname{0}
\expandafter\def\csname cvd@g1.TPR_calibrated|audioseal_base_a0.5|presence|P4a+A|appraisal\endcsname{300}
\expandafter\def\csname cv@g1.TPR_calibrated|audioseal_base_a0.5|presence|P4a+A|calibration\endcsname{0.0033}
\expandafter\def\csname cvlo@g1.TPR_calibrated|audioseal_base_a0.5|presence|P4a+A|calibration\endcsname{0.0}
\expandafter\def\csname cvhi@g1.TPR_calibrated|audioseal_base_a0.5|presence|P4a+A|calibration\endcsname{1.0}
\expandafter\def\csname cvn@g1.TPR_calibrated|audioseal_base_a0.5|presence|P4a+A|calibration\endcsname{1}
\expandafter\def\csname cvd@g1.TPR_calibrated|audioseal_base_a0.5|presence|P4a+A|calibration\endcsname{300}
\expandafter\def\csname cv@g1.TPR_calibrated|audioseal_base_a0.5|presence|P4a|appraisal\endcsname{0}
\expandafter\def\csname cvlo@g1.TPR_calibrated|audioseal_base_a0.5|presence|P4a|appraisal\endcsname{0.0}
\expandafter\def\csname cvhi@g1.TPR_calibrated|audioseal_base_a0.5|presence|P4a|appraisal\endcsname{0.0}
\expandafter\def\csname cvn@g1.TPR_calibrated|audioseal_base_a0.5|presence|P4a|appraisal\endcsname{0}
\expandafter\def\csname cvd@g1.TPR_calibrated|audioseal_base_a0.5|presence|P4a|appraisal\endcsname{300}
\expandafter\def\csname cv@g1.TPR_calibrated|audioseal_base_a0.5|presence|P4a|calibration\endcsname{0}
\expandafter\def\csname cvlo@g1.TPR_calibrated|audioseal_base_a0.5|presence|P4a|calibration\endcsname{0.0}
\expandafter\def\csname cvhi@g1.TPR_calibrated|audioseal_base_a0.5|presence|P4a|calibration\endcsname{0.0}
\expandafter\def\csname cvn@g1.TPR_calibrated|audioseal_base_a0.5|presence|P4a|calibration\endcsname{0}
\expandafter\def\csname cvd@g1.TPR_calibrated|audioseal_base_a0.5|presence|P4a|calibration\endcsname{300}
\expandafter\def\csname cv@g1.TPR_calibrated|audioseal_base|payload16|C0|appraisal\endcsname{1}
\expandafter\def\csname cvlo@g1.TPR_calibrated|audioseal_base|payload16|C0|appraisal\endcsname{100.0}
\expandafter\def\csname cvhi@g1.TPR_calibrated|audioseal_base|payload16|C0|appraisal\endcsname{100.0}
\expandafter\def\csname cvn@g1.TPR_calibrated|audioseal_base|payload16|C0|appraisal\endcsname{300}
\expandafter\def\csname cvd@g1.TPR_calibrated|audioseal_base|payload16|C0|appraisal\endcsname{300}
\expandafter\def\csname cv@g1.TPR_calibrated|audioseal_base|payload16|C0|calibration\endcsname{1}
\expandafter\def\csname cvlo@g1.TPR_calibrated|audioseal_base|payload16|C0|calibration\endcsname{100.0}
\expandafter\def\csname cvhi@g1.TPR_calibrated|audioseal_base|payload16|C0|calibration\endcsname{100.0}
\expandafter\def\csname cvn@g1.TPR_calibrated|audioseal_base|payload16|C0|calibration\endcsname{300}
\expandafter\def\csname cvd@g1.TPR_calibrated|audioseal_base|payload16|C0|calibration\endcsname{300}
\expandafter\def\csname cv@g1.TPR_calibrated|audioseal_base|payload16|P1+A|appraisal\endcsname{0}
\expandafter\def\csname cvlo@g1.TPR_calibrated|audioseal_base|payload16|P1+A|appraisal\endcsname{0.0}
\expandafter\def\csname cvhi@g1.TPR_calibrated|audioseal_base|payload16|P1+A|appraisal\endcsname{0.0}
\expandafter\def\csname cvn@g1.TPR_calibrated|audioseal_base|payload16|P1+A|appraisal\endcsname{0}
\expandafter\def\csname cvd@g1.TPR_calibrated|audioseal_base|payload16|P1+A|appraisal\endcsname{300}
\expandafter\def\csname cv@g1.TPR_calibrated|audioseal_base|payload16|P1+A|calibration\endcsname{0}
\expandafter\def\csname cvlo@g1.TPR_calibrated|audioseal_base|payload16|P1+A|calibration\endcsname{0.0}
\expandafter\def\csname cvhi@g1.TPR_calibrated|audioseal_base|payload16|P1+A|calibration\endcsname{0.0}
\expandafter\def\csname cvn@g1.TPR_calibrated|audioseal_base|payload16|P1+A|calibration\endcsname{0}
\expandafter\def\csname cvd@g1.TPR_calibrated|audioseal_base|payload16|P1+A|calibration\endcsname{300}
\expandafter\def\csname cv@g1.TPR_calibrated|audioseal_base|payload16|P1|appraisal\endcsname{0}
\expandafter\def\csname cvlo@g1.TPR_calibrated|audioseal_base|payload16|P1|appraisal\endcsname{0.0}
\expandafter\def\csname cvhi@g1.TPR_calibrated|audioseal_base|payload16|P1|appraisal\endcsname{0.0}
\expandafter\def\csname cvn@g1.TPR_calibrated|audioseal_base|payload16|P1|appraisal\endcsname{0}
\expandafter\def\csname cvd@g1.TPR_calibrated|audioseal_base|payload16|P1|appraisal\endcsname{300}
\expandafter\def\csname cv@g1.TPR_calibrated|audioseal_base|payload16|P1|calibration\endcsname{0.0033}
\expandafter\def\csname cvlo@g1.TPR_calibrated|audioseal_base|payload16|P1|calibration\endcsname{0.0}
\expandafter\def\csname cvhi@g1.TPR_calibrated|audioseal_base|payload16|P1|calibration\endcsname{1.0}
\expandafter\def\csname cvn@g1.TPR_calibrated|audioseal_base|payload16|P1|calibration\endcsname{1}
\expandafter\def\csname cvd@g1.TPR_calibrated|audioseal_base|payload16|P1|calibration\endcsname{300}
\expandafter\def\csname cv@g1.TPR_calibrated|audioseal_base|payload16|P2+A|appraisal\endcsname{0}
\expandafter\def\csname cvlo@g1.TPR_calibrated|audioseal_base|payload16|P2+A|appraisal\endcsname{0.0}
\expandafter\def\csname cvhi@g1.TPR_calibrated|audioseal_base|payload16|P2+A|appraisal\endcsname{0.0}
\expandafter\def\csname cvn@g1.TPR_calibrated|audioseal_base|payload16|P2+A|appraisal\endcsname{0}
\expandafter\def\csname cvd@g1.TPR_calibrated|audioseal_base|payload16|P2+A|appraisal\endcsname{300}
\expandafter\def\csname cv@g1.TPR_calibrated|audioseal_base|payload16|P2+A|calibration\endcsname{0}
\expandafter\def\csname cvlo@g1.TPR_calibrated|audioseal_base|payload16|P2+A|calibration\endcsname{0.0}
\expandafter\def\csname cvhi@g1.TPR_calibrated|audioseal_base|payload16|P2+A|calibration\endcsname{0.0}
\expandafter\def\csname cvn@g1.TPR_calibrated|audioseal_base|payload16|P2+A|calibration\endcsname{0}
\expandafter\def\csname cvd@g1.TPR_calibrated|audioseal_base|payload16|P2+A|calibration\endcsname{300}
\expandafter\def\csname cv@g1.TPR_calibrated|audioseal_base|payload16|P2|appraisal\endcsname{0.967}
\expandafter\def\csname cvlo@g1.TPR_calibrated|audioseal_base|payload16|P2|appraisal\endcsname{94.1}
\expandafter\def\csname cvhi@g1.TPR_calibrated|audioseal_base|payload16|P2|appraisal\endcsname{98.7}
\expandafter\def\csname cvn@g1.TPR_calibrated|audioseal_base|payload16|P2|appraisal\endcsname{290}
\expandafter\def\csname cvd@g1.TPR_calibrated|audioseal_base|payload16|P2|appraisal\endcsname{300}
\expandafter\def\csname cv@g1.TPR_calibrated|audioseal_base|payload16|P2|calibration\endcsname{0.983}
\expandafter\def\csname cvlo@g1.TPR_calibrated|audioseal_base|payload16|P2|calibration\endcsname{96.4}
\expandafter\def\csname cvhi@g1.TPR_calibrated|audioseal_base|payload16|P2|calibration\endcsname{99.7}
\expandafter\def\csname cvn@g1.TPR_calibrated|audioseal_base|payload16|P2|calibration\endcsname{295}
\expandafter\def\csname cvd@g1.TPR_calibrated|audioseal_base|payload16|P2|calibration\endcsname{300}
\expandafter\def\csname cv@g1.TPR_calibrated|audioseal_base|payload16|P3+A|appraisal\endcsname{0}
\expandafter\def\csname cvlo@g1.TPR_calibrated|audioseal_base|payload16|P3+A|appraisal\endcsname{0.0}
\expandafter\def\csname cvhi@g1.TPR_calibrated|audioseal_base|payload16|P3+A|appraisal\endcsname{0.0}
\expandafter\def\csname cvn@g1.TPR_calibrated|audioseal_base|payload16|P3+A|appraisal\endcsname{0}
\expandafter\def\csname cvd@g1.TPR_calibrated|audioseal_base|payload16|P3+A|appraisal\endcsname{300}
\expandafter\def\csname cv@g1.TPR_calibrated|audioseal_base|payload16|P3+A|calibration\endcsname{0}
\expandafter\def\csname cvlo@g1.TPR_calibrated|audioseal_base|payload16|P3+A|calibration\endcsname{0.0}
\expandafter\def\csname cvhi@g1.TPR_calibrated|audioseal_base|payload16|P3+A|calibration\endcsname{0.0}
\expandafter\def\csname cvn@g1.TPR_calibrated|audioseal_base|payload16|P3+A|calibration\endcsname{0}
\expandafter\def\csname cvd@g1.TPR_calibrated|audioseal_base|payload16|P3+A|calibration\endcsname{300}
\expandafter\def\csname cv@g1.TPR_calibrated|audioseal_base|payload16|P3|appraisal\endcsname{0}
\expandafter\def\csname cvlo@g1.TPR_calibrated|audioseal_base|payload16|P3|appraisal\endcsname{0.0}
\expandafter\def\csname cvhi@g1.TPR_calibrated|audioseal_base|payload16|P3|appraisal\endcsname{0.0}
\expandafter\def\csname cvn@g1.TPR_calibrated|audioseal_base|payload16|P3|appraisal\endcsname{0}
\expandafter\def\csname cvd@g1.TPR_calibrated|audioseal_base|payload16|P3|appraisal\endcsname{300}
\expandafter\def\csname cv@g1.TPR_calibrated|audioseal_base|payload16|P3|calibration\endcsname{0}
\expandafter\def\csname cvlo@g1.TPR_calibrated|audioseal_base|payload16|P3|calibration\endcsname{0.0}
\expandafter\def\csname cvhi@g1.TPR_calibrated|audioseal_base|payload16|P3|calibration\endcsname{0.0}
\expandafter\def\csname cvn@g1.TPR_calibrated|audioseal_base|payload16|P3|calibration\endcsname{0}
\expandafter\def\csname cvd@g1.TPR_calibrated|audioseal_base|payload16|P3|calibration\endcsname{300}
\expandafter\def\csname cv@g1.TPR_calibrated|audioseal_base|payload16|P4a+A|appraisal\endcsname{0}
\expandafter\def\csname cvlo@g1.TPR_calibrated|audioseal_base|payload16|P4a+A|appraisal\endcsname{0.0}
\expandafter\def\csname cvhi@g1.TPR_calibrated|audioseal_base|payload16|P4a+A|appraisal\endcsname{0.0}
\expandafter\def\csname cvn@g1.TPR_calibrated|audioseal_base|payload16|P4a+A|appraisal\endcsname{0}
\expandafter\def\csname cvd@g1.TPR_calibrated|audioseal_base|payload16|P4a+A|appraisal\endcsname{300}
\expandafter\def\csname cv@g1.TPR_calibrated|audioseal_base|payload16|P4a+A|calibration\endcsname{0}
\expandafter\def\csname cvlo@g1.TPR_calibrated|audioseal_base|payload16|P4a+A|calibration\endcsname{0.0}
\expandafter\def\csname cvhi@g1.TPR_calibrated|audioseal_base|payload16|P4a+A|calibration\endcsname{0.0}
\expandafter\def\csname cvn@g1.TPR_calibrated|audioseal_base|payload16|P4a+A|calibration\endcsname{0}
\expandafter\def\csname cvd@g1.TPR_calibrated|audioseal_base|payload16|P4a+A|calibration\endcsname{300}
\expandafter\def\csname cv@g1.TPR_calibrated|audioseal_base|payload16|P4a|appraisal\endcsname{0}
\expandafter\def\csname cvlo@g1.TPR_calibrated|audioseal_base|payload16|P4a|appraisal\endcsname{0.0}
\expandafter\def\csname cvhi@g1.TPR_calibrated|audioseal_base|payload16|P4a|appraisal\endcsname{0.0}
\expandafter\def\csname cvn@g1.TPR_calibrated|audioseal_base|payload16|P4a|appraisal\endcsname{0}
\expandafter\def\csname cvd@g1.TPR_calibrated|audioseal_base|payload16|P4a|appraisal\endcsname{300}
\expandafter\def\csname cv@g1.TPR_calibrated|audioseal_base|payload16|P4a|calibration\endcsname{0}
\expandafter\def\csname cvlo@g1.TPR_calibrated|audioseal_base|payload16|P4a|calibration\endcsname{0.0}
\expandafter\def\csname cvhi@g1.TPR_calibrated|audioseal_base|payload16|P4a|calibration\endcsname{0.0}
\expandafter\def\csname cvn@g1.TPR_calibrated|audioseal_base|payload16|P4a|calibration\endcsname{0}
\expandafter\def\csname cvd@g1.TPR_calibrated|audioseal_base|payload16|P4a|calibration\endcsname{300}
\expandafter\def\csname cv@g1.TPR_calibrated|audioseal_base|presence|C0|appraisal\endcsname{1}
\expandafter\def\csname cvlo@g1.TPR_calibrated|audioseal_base|presence|C0|appraisal\endcsname{100.0}
\expandafter\def\csname cvhi@g1.TPR_calibrated|audioseal_base|presence|C0|appraisal\endcsname{100.0}
\expandafter\def\csname cvn@g1.TPR_calibrated|audioseal_base|presence|C0|appraisal\endcsname{300}
\expandafter\def\csname cvd@g1.TPR_calibrated|audioseal_base|presence|C0|appraisal\endcsname{300}
\expandafter\def\csname cv@g1.TPR_calibrated|audioseal_base|presence|C0|calibration\endcsname{1}
\expandafter\def\csname cvlo@g1.TPR_calibrated|audioseal_base|presence|C0|calibration\endcsname{100.0}
\expandafter\def\csname cvhi@g1.TPR_calibrated|audioseal_base|presence|C0|calibration\endcsname{100.0}
\expandafter\def\csname cvn@g1.TPR_calibrated|audioseal_base|presence|C0|calibration\endcsname{300}
\expandafter\def\csname cvd@g1.TPR_calibrated|audioseal_base|presence|C0|calibration\endcsname{300}
\expandafter\def\csname cv@g1.TPR_calibrated|audioseal_base|presence|P1+A|appraisal\endcsname{0.0233}
\expandafter\def\csname cvlo@g1.TPR_calibrated|audioseal_base|presence|P1+A|appraisal\endcsname{1.0}
\expandafter\def\csname cvhi@g1.TPR_calibrated|audioseal_base|presence|P1+A|appraisal\endcsname{4.3}
\expandafter\def\csname cvn@g1.TPR_calibrated|audioseal_base|presence|P1+A|appraisal\endcsname{7}
\expandafter\def\csname cvd@g1.TPR_calibrated|audioseal_base|presence|P1+A|appraisal\endcsname{300}
\expandafter\def\csname cv@g1.TPR_calibrated|audioseal_base|presence|P1+A|calibration\endcsname{0.02}
\expandafter\def\csname cvlo@g1.TPR_calibrated|audioseal_base|presence|P1+A|calibration\endcsname{0.7}
\expandafter\def\csname cvhi@g1.TPR_calibrated|audioseal_base|presence|P1+A|calibration\endcsname{3.7}
\expandafter\def\csname cvn@g1.TPR_calibrated|audioseal_base|presence|P1+A|calibration\endcsname{6}
\expandafter\def\csname cvd@g1.TPR_calibrated|audioseal_base|presence|P1+A|calibration\endcsname{300}
\expandafter\def\csname cv@g1.TPR_calibrated|audioseal_base|presence|P1|appraisal\endcsname{0.333}
\expandafter\def\csname cvlo@g1.TPR_calibrated|audioseal_base|presence|P1|appraisal\endcsname{26.0}
\expandafter\def\csname cvhi@g1.TPR_calibrated|audioseal_base|presence|P1|appraisal\endcsname{40.7}
\expandafter\def\csname cvn@g1.TPR_calibrated|audioseal_base|presence|P1|appraisal\endcsname{100}
\expandafter\def\csname cvd@g1.TPR_calibrated|audioseal_base|presence|P1|appraisal\endcsname{300}
\expandafter\def\csname cv@g1.TPR_calibrated|audioseal_base|presence|P1|calibration\endcsname{0.313}
\expandafter\def\csname cvlo@g1.TPR_calibrated|audioseal_base|presence|P1|calibration\endcsname{24.9}
\expandafter\def\csname cvhi@g1.TPR_calibrated|audioseal_base|presence|P1|calibration\endcsname{38.6}
\expandafter\def\csname cvn@g1.TPR_calibrated|audioseal_base|presence|P1|calibration\endcsname{94}
\expandafter\def\csname cvd@g1.TPR_calibrated|audioseal_base|presence|P1|calibration\endcsname{300}
\expandafter\def\csname cv@g1.TPR_calibrated|audioseal_base|presence|P2+A|appraisal\endcsname{0.0267}
\expandafter\def\csname cvlo@g1.TPR_calibrated|audioseal_base|presence|P2+A|appraisal\endcsname{1.0}
\expandafter\def\csname cvhi@g1.TPR_calibrated|audioseal_base|presence|P2+A|appraisal\endcsname{4.7}
\expandafter\def\csname cvn@g1.TPR_calibrated|audioseal_base|presence|P2+A|appraisal\endcsname{8}
\expandafter\def\csname cvd@g1.TPR_calibrated|audioseal_base|presence|P2+A|appraisal\endcsname{300}
\expandafter\def\csname cv@g1.TPR_calibrated|audioseal_base|presence|P2+A|calibration\endcsname{0.0267}
\expandafter\def\csname cvlo@g1.TPR_calibrated|audioseal_base|presence|P2+A|calibration\endcsname{1.0}
\expandafter\def\csname cvhi@g1.TPR_calibrated|audioseal_base|presence|P2+A|calibration\endcsname{4.9}
\expandafter\def\csname cvn@g1.TPR_calibrated|audioseal_base|presence|P2+A|calibration\endcsname{8}
\expandafter\def\csname cvd@g1.TPR_calibrated|audioseal_base|presence|P2+A|calibration\endcsname{300}
\expandafter\def\csname cv@g1.TPR_calibrated|audioseal_base|presence|P2|appraisal\endcsname{0.973}
\expandafter\def\csname cvlo@g1.TPR_calibrated|audioseal_base|presence|P2|appraisal\endcsname{95.3}
\expandafter\def\csname cvhi@g1.TPR_calibrated|audioseal_base|presence|P2|appraisal\endcsname{99.0}
\expandafter\def\csname cvn@g1.TPR_calibrated|audioseal_base|presence|P2|appraisal\endcsname{292}
\expandafter\def\csname cvd@g1.TPR_calibrated|audioseal_base|presence|P2|appraisal\endcsname{300}
\expandafter\def\csname cv@g1.TPR_calibrated|audioseal_base|presence|P2|calibration\endcsname{0.993}
\expandafter\def\csname cvlo@g1.TPR_calibrated|audioseal_base|presence|P2|calibration\endcsname{98.3}
\expandafter\def\csname cvhi@g1.TPR_calibrated|audioseal_base|presence|P2|calibration\endcsname{100.0}
\expandafter\def\csname cvn@g1.TPR_calibrated|audioseal_base|presence|P2|calibration\endcsname{298}
\expandafter\def\csname cvd@g1.TPR_calibrated|audioseal_base|presence|P2|calibration\endcsname{300}
\expandafter\def\csname cv@g1.TPR_calibrated|audioseal_base|presence|P3+A|appraisal\endcsname{0.0133}
\expandafter\def\csname cvlo@g1.TPR_calibrated|audioseal_base|presence|P3+A|appraisal\endcsname{0.3}
\expandafter\def\csname cvhi@g1.TPR_calibrated|audioseal_base|presence|P3+A|appraisal\endcsname{2.7}
\expandafter\def\csname cvn@g1.TPR_calibrated|audioseal_base|presence|P3+A|appraisal\endcsname{4}
\expandafter\def\csname cvd@g1.TPR_calibrated|audioseal_base|presence|P3+A|appraisal\endcsname{300}
\expandafter\def\csname cv@g1.TPR_calibrated|audioseal_base|presence|P3+A|calibration\endcsname{0.01}
\expandafter\def\csname cvlo@g1.TPR_calibrated|audioseal_base|presence|P3+A|calibration\endcsname{0.0}
\expandafter\def\csname cvhi@g1.TPR_calibrated|audioseal_base|presence|P3+A|calibration\endcsname{2.3}
\expandafter\def\csname cvn@g1.TPR_calibrated|audioseal_base|presence|P3+A|calibration\endcsname{3}
\expandafter\def\csname cvd@g1.TPR_calibrated|audioseal_base|presence|P3+A|calibration\endcsname{300}
\expandafter\def\csname cv@g1.TPR_calibrated|audioseal_base|presence|P3|appraisal\endcsname{0.44}
\expandafter\def\csname cvlo@g1.TPR_calibrated|audioseal_base|presence|P3|appraisal\endcsname{37.7}
\expandafter\def\csname cvhi@g1.TPR_calibrated|audioseal_base|presence|P3|appraisal\endcsname{50.7}
\expandafter\def\csname cvn@g1.TPR_calibrated|audioseal_base|presence|P3|appraisal\endcsname{132}
\expandafter\def\csname cvd@g1.TPR_calibrated|audioseal_base|presence|P3|appraisal\endcsname{300}
\expandafter\def\csname cv@g1.TPR_calibrated|audioseal_base|presence|P3|calibration\endcsname{0.427}
\expandafter\def\csname cvlo@g1.TPR_calibrated|audioseal_base|presence|P3|calibration\endcsname{36.1}
\expandafter\def\csname cvhi@g1.TPR_calibrated|audioseal_base|presence|P3|calibration\endcsname{49.3}
\expandafter\def\csname cvn@g1.TPR_calibrated|audioseal_base|presence|P3|calibration\endcsname{128}
\expandafter\def\csname cvd@g1.TPR_calibrated|audioseal_base|presence|P3|calibration\endcsname{300}
\expandafter\def\csname cv@g1.TPR_calibrated|audioseal_base|presence|P4a+A|appraisal\endcsname{0}
\expandafter\def\csname cvlo@g1.TPR_calibrated|audioseal_base|presence|P4a+A|appraisal\endcsname{0.0}
\expandafter\def\csname cvhi@g1.TPR_calibrated|audioseal_base|presence|P4a+A|appraisal\endcsname{0.0}
\expandafter\def\csname cvn@g1.TPR_calibrated|audioseal_base|presence|P4a+A|appraisal\endcsname{0}
\expandafter\def\csname cvd@g1.TPR_calibrated|audioseal_base|presence|P4a+A|appraisal\endcsname{300}
\expandafter\def\csname cv@g1.TPR_calibrated|audioseal_base|presence|P4a+A|calibration\endcsname{0.0033}
\expandafter\def\csname cvlo@g1.TPR_calibrated|audioseal_base|presence|P4a+A|calibration\endcsname{0.0}
\expandafter\def\csname cvhi@g1.TPR_calibrated|audioseal_base|presence|P4a+A|calibration\endcsname{1.0}
\expandafter\def\csname cvn@g1.TPR_calibrated|audioseal_base|presence|P4a+A|calibration\endcsname{1}
\expandafter\def\csname cvd@g1.TPR_calibrated|audioseal_base|presence|P4a+A|calibration\endcsname{300}
\expandafter\def\csname cv@g1.TPR_calibrated|audioseal_base|presence|P4a|appraisal\endcsname{0.0467}
\expandafter\def\csname cvlo@g1.TPR_calibrated|audioseal_base|presence|P4a|appraisal\endcsname{2.3}
\expandafter\def\csname cvhi@g1.TPR_calibrated|audioseal_base|presence|P4a|appraisal\endcsname{7.2}
\expandafter\def\csname cvn@g1.TPR_calibrated|audioseal_base|presence|P4a|appraisal\endcsname{14}
\expandafter\def\csname cvd@g1.TPR_calibrated|audioseal_base|presence|P4a|appraisal\endcsname{300}
\expandafter\def\csname cv@g1.TPR_calibrated|audioseal_base|presence|P4a|calibration\endcsname{0.0367}
\expandafter\def\csname cvlo@g1.TPR_calibrated|audioseal_base|presence|P4a|calibration\endcsname{1.4}
\expandafter\def\csname cvhi@g1.TPR_calibrated|audioseal_base|presence|P4a|calibration\endcsname{6.3}
\expandafter\def\csname cvn@g1.TPR_calibrated|audioseal_base|presence|P4a|calibration\endcsname{11}
\expandafter\def\csname cvd@g1.TPR_calibrated|audioseal_base|presence|P4a|calibration\endcsname{300}
\expandafter\def\csname cv@g1.TPR_calibrated|audioseal_streaming_a0.5|payload16|C0|appraisal\endcsname{1}
\expandafter\def\csname cvlo@g1.TPR_calibrated|audioseal_streaming_a0.5|payload16|C0|appraisal\endcsname{100.0}
\expandafter\def\csname cvhi@g1.TPR_calibrated|audioseal_streaming_a0.5|payload16|C0|appraisal\endcsname{100.0}
\expandafter\def\csname cvn@g1.TPR_calibrated|audioseal_streaming_a0.5|payload16|C0|appraisal\endcsname{300}
\expandafter\def\csname cvd@g1.TPR_calibrated|audioseal_streaming_a0.5|payload16|C0|appraisal\endcsname{300}
\expandafter\def\csname cv@g1.TPR_calibrated|audioseal_streaming_a0.5|payload16|C0|calibration\endcsname{1}
\expandafter\def\csname cvlo@g1.TPR_calibrated|audioseal_streaming_a0.5|payload16|C0|calibration\endcsname{100.0}
\expandafter\def\csname cvhi@g1.TPR_calibrated|audioseal_streaming_a0.5|payload16|C0|calibration\endcsname{100.0}
\expandafter\def\csname cvn@g1.TPR_calibrated|audioseal_streaming_a0.5|payload16|C0|calibration\endcsname{300}
\expandafter\def\csname cvd@g1.TPR_calibrated|audioseal_streaming_a0.5|payload16|C0|calibration\endcsname{300}
\expandafter\def\csname cv@g1.TPR_calibrated|audioseal_streaming_a0.5|payload16|P1+A|appraisal\endcsname{0}
\expandafter\def\csname cvlo@g1.TPR_calibrated|audioseal_streaming_a0.5|payload16|P1+A|appraisal\endcsname{0.0}
\expandafter\def\csname cvhi@g1.TPR_calibrated|audioseal_streaming_a0.5|payload16|P1+A|appraisal\endcsname{0.0}
\expandafter\def\csname cvn@g1.TPR_calibrated|audioseal_streaming_a0.5|payload16|P1+A|appraisal\endcsname{0}
\expandafter\def\csname cvd@g1.TPR_calibrated|audioseal_streaming_a0.5|payload16|P1+A|appraisal\endcsname{300}
\expandafter\def\csname cv@g1.TPR_calibrated|audioseal_streaming_a0.5|payload16|P1+A|calibration\endcsname{0}
\expandafter\def\csname cvlo@g1.TPR_calibrated|audioseal_streaming_a0.5|payload16|P1+A|calibration\endcsname{0.0}
\expandafter\def\csname cvhi@g1.TPR_calibrated|audioseal_streaming_a0.5|payload16|P1+A|calibration\endcsname{0.0}
\expandafter\def\csname cvn@g1.TPR_calibrated|audioseal_streaming_a0.5|payload16|P1+A|calibration\endcsname{0}
\expandafter\def\csname cvd@g1.TPR_calibrated|audioseal_streaming_a0.5|payload16|P1+A|calibration\endcsname{300}
\expandafter\def\csname cv@g1.TPR_calibrated|audioseal_streaming_a0.5|payload16|P1|appraisal\endcsname{0}
\expandafter\def\csname cvlo@g1.TPR_calibrated|audioseal_streaming_a0.5|payload16|P1|appraisal\endcsname{0.0}
\expandafter\def\csname cvhi@g1.TPR_calibrated|audioseal_streaming_a0.5|payload16|P1|appraisal\endcsname{0.0}
\expandafter\def\csname cvn@g1.TPR_calibrated|audioseal_streaming_a0.5|payload16|P1|appraisal\endcsname{0}
\expandafter\def\csname cvd@g1.TPR_calibrated|audioseal_streaming_a0.5|payload16|P1|appraisal\endcsname{300}
\expandafter\def\csname cv@g1.TPR_calibrated|audioseal_streaming_a0.5|payload16|P1|calibration\endcsname{0}
\expandafter\def\csname cvlo@g1.TPR_calibrated|audioseal_streaming_a0.5|payload16|P1|calibration\endcsname{0.0}
\expandafter\def\csname cvhi@g1.TPR_calibrated|audioseal_streaming_a0.5|payload16|P1|calibration\endcsname{0.0}
\expandafter\def\csname cvn@g1.TPR_calibrated|audioseal_streaming_a0.5|payload16|P1|calibration\endcsname{0}
\expandafter\def\csname cvd@g1.TPR_calibrated|audioseal_streaming_a0.5|payload16|P1|calibration\endcsname{300}
\expandafter\def\csname cv@g1.TPR_calibrated|audioseal_streaming_a0.5|payload16|P2+A|appraisal\endcsname{0}
\expandafter\def\csname cvlo@g1.TPR_calibrated|audioseal_streaming_a0.5|payload16|P2+A|appraisal\endcsname{0.0}
\expandafter\def\csname cvhi@g1.TPR_calibrated|audioseal_streaming_a0.5|payload16|P2+A|appraisal\endcsname{0.0}
\expandafter\def\csname cvn@g1.TPR_calibrated|audioseal_streaming_a0.5|payload16|P2+A|appraisal\endcsname{0}
\expandafter\def\csname cvd@g1.TPR_calibrated|audioseal_streaming_a0.5|payload16|P2+A|appraisal\endcsname{300}
\expandafter\def\csname cv@g1.TPR_calibrated|audioseal_streaming_a0.5|payload16|P2+A|calibration\endcsname{0}
\expandafter\def\csname cvlo@g1.TPR_calibrated|audioseal_streaming_a0.5|payload16|P2+A|calibration\endcsname{0.0}
\expandafter\def\csname cvhi@g1.TPR_calibrated|audioseal_streaming_a0.5|payload16|P2+A|calibration\endcsname{0.0}
\expandafter\def\csname cvn@g1.TPR_calibrated|audioseal_streaming_a0.5|payload16|P2+A|calibration\endcsname{0}
\expandafter\def\csname cvd@g1.TPR_calibrated|audioseal_streaming_a0.5|payload16|P2+A|calibration\endcsname{300}
\expandafter\def\csname cv@g1.TPR_calibrated|audioseal_streaming_a0.5|payload16|P2|appraisal\endcsname{0.0967}
\expandafter\def\csname cvlo@g1.TPR_calibrated|audioseal_streaming_a0.5|payload16|P2|appraisal\endcsname{6.3}
\expandafter\def\csname cvhi@g1.TPR_calibrated|audioseal_streaming_a0.5|payload16|P2|appraisal\endcsname{13.2}
\expandafter\def\csname cvn@g1.TPR_calibrated|audioseal_streaming_a0.5|payload16|P2|appraisal\endcsname{29}
\expandafter\def\csname cvd@g1.TPR_calibrated|audioseal_streaming_a0.5|payload16|P2|appraisal\endcsname{300}
\expandafter\def\csname cv@g1.TPR_calibrated|audioseal_streaming_a0.5|payload16|P2|calibration\endcsname{0.11}
\expandafter\def\csname cvlo@g1.TPR_calibrated|audioseal_streaming_a0.5|payload16|P2|calibration\endcsname{7.6}
\expandafter\def\csname cvhi@g1.TPR_calibrated|audioseal_streaming_a0.5|payload16|P2|calibration\endcsname{14.8}
\expandafter\def\csname cvn@g1.TPR_calibrated|audioseal_streaming_a0.5|payload16|P2|calibration\endcsname{33}
\expandafter\def\csname cvd@g1.TPR_calibrated|audioseal_streaming_a0.5|payload16|P2|calibration\endcsname{300}
\expandafter\def\csname cv@g1.TPR_calibrated|audioseal_streaming_a0.5|payload16|P3+A|appraisal\endcsname{0}
\expandafter\def\csname cvlo@g1.TPR_calibrated|audioseal_streaming_a0.5|payload16|P3+A|appraisal\endcsname{0.0}
\expandafter\def\csname cvhi@g1.TPR_calibrated|audioseal_streaming_a0.5|payload16|P3+A|appraisal\endcsname{0.0}
\expandafter\def\csname cvn@g1.TPR_calibrated|audioseal_streaming_a0.5|payload16|P3+A|appraisal\endcsname{0}
\expandafter\def\csname cvd@g1.TPR_calibrated|audioseal_streaming_a0.5|payload16|P3+A|appraisal\endcsname{300}
\expandafter\def\csname cv@g1.TPR_calibrated|audioseal_streaming_a0.5|payload16|P3+A|calibration\endcsname{0}
\expandafter\def\csname cvlo@g1.TPR_calibrated|audioseal_streaming_a0.5|payload16|P3+A|calibration\endcsname{0.0}
\expandafter\def\csname cvhi@g1.TPR_calibrated|audioseal_streaming_a0.5|payload16|P3+A|calibration\endcsname{0.0}
\expandafter\def\csname cvn@g1.TPR_calibrated|audioseal_streaming_a0.5|payload16|P3+A|calibration\endcsname{0}
\expandafter\def\csname cvd@g1.TPR_calibrated|audioseal_streaming_a0.5|payload16|P3+A|calibration\endcsname{300}
\expandafter\def\csname cv@g1.TPR_calibrated|audioseal_streaming_a0.5|payload16|P3|appraisal\endcsname{0}
\expandafter\def\csname cvlo@g1.TPR_calibrated|audioseal_streaming_a0.5|payload16|P3|appraisal\endcsname{0.0}
\expandafter\def\csname cvhi@g1.TPR_calibrated|audioseal_streaming_a0.5|payload16|P3|appraisal\endcsname{0.0}
\expandafter\def\csname cvn@g1.TPR_calibrated|audioseal_streaming_a0.5|payload16|P3|appraisal\endcsname{0}
\expandafter\def\csname cvd@g1.TPR_calibrated|audioseal_streaming_a0.5|payload16|P3|appraisal\endcsname{300}
\expandafter\def\csname cv@g1.TPR_calibrated|audioseal_streaming_a0.5|payload16|P3|calibration\endcsname{0}
\expandafter\def\csname cvlo@g1.TPR_calibrated|audioseal_streaming_a0.5|payload16|P3|calibration\endcsname{0.0}
\expandafter\def\csname cvhi@g1.TPR_calibrated|audioseal_streaming_a0.5|payload16|P3|calibration\endcsname{0.0}
\expandafter\def\csname cvn@g1.TPR_calibrated|audioseal_streaming_a0.5|payload16|P3|calibration\endcsname{0}
\expandafter\def\csname cvd@g1.TPR_calibrated|audioseal_streaming_a0.5|payload16|P3|calibration\endcsname{300}
\expandafter\def\csname cv@g1.TPR_calibrated|audioseal_streaming_a0.5|payload16|P4a+A|appraisal\endcsname{0}
\expandafter\def\csname cvlo@g1.TPR_calibrated|audioseal_streaming_a0.5|payload16|P4a+A|appraisal\endcsname{0.0}
\expandafter\def\csname cvhi@g1.TPR_calibrated|audioseal_streaming_a0.5|payload16|P4a+A|appraisal\endcsname{0.0}
\expandafter\def\csname cvn@g1.TPR_calibrated|audioseal_streaming_a0.5|payload16|P4a+A|appraisal\endcsname{0}
\expandafter\def\csname cvd@g1.TPR_calibrated|audioseal_streaming_a0.5|payload16|P4a+A|appraisal\endcsname{300}
\expandafter\def\csname cv@g1.TPR_calibrated|audioseal_streaming_a0.5|payload16|P4a+A|calibration\endcsname{0}
\expandafter\def\csname cvlo@g1.TPR_calibrated|audioseal_streaming_a0.5|payload16|P4a+A|calibration\endcsname{0.0}
\expandafter\def\csname cvhi@g1.TPR_calibrated|audioseal_streaming_a0.5|payload16|P4a+A|calibration\endcsname{0.0}
\expandafter\def\csname cvn@g1.TPR_calibrated|audioseal_streaming_a0.5|payload16|P4a+A|calibration\endcsname{0}
\expandafter\def\csname cvd@g1.TPR_calibrated|audioseal_streaming_a0.5|payload16|P4a+A|calibration\endcsname{300}
\expandafter\def\csname cv@g1.TPR_calibrated|audioseal_streaming_a0.5|payload16|P4a|appraisal\endcsname{0}
\expandafter\def\csname cvlo@g1.TPR_calibrated|audioseal_streaming_a0.5|payload16|P4a|appraisal\endcsname{0.0}
\expandafter\def\csname cvhi@g1.TPR_calibrated|audioseal_streaming_a0.5|payload16|P4a|appraisal\endcsname{0.0}
\expandafter\def\csname cvn@g1.TPR_calibrated|audioseal_streaming_a0.5|payload16|P4a|appraisal\endcsname{0}
\expandafter\def\csname cvd@g1.TPR_calibrated|audioseal_streaming_a0.5|payload16|P4a|appraisal\endcsname{300}
\expandafter\def\csname cv@g1.TPR_calibrated|audioseal_streaming_a0.5|payload16|P4a|calibration\endcsname{0}
\expandafter\def\csname cvlo@g1.TPR_calibrated|audioseal_streaming_a0.5|payload16|P4a|calibration\endcsname{0.0}
\expandafter\def\csname cvhi@g1.TPR_calibrated|audioseal_streaming_a0.5|payload16|P4a|calibration\endcsname{0.0}
\expandafter\def\csname cvn@g1.TPR_calibrated|audioseal_streaming_a0.5|payload16|P4a|calibration\endcsname{0}
\expandafter\def\csname cvd@g1.TPR_calibrated|audioseal_streaming_a0.5|payload16|P4a|calibration\endcsname{300}
\expandafter\def\csname cv@g1.TPR_calibrated|audioseal_streaming_a0.5|presence|C0|appraisal\endcsname{1}
\expandafter\def\csname cvlo@g1.TPR_calibrated|audioseal_streaming_a0.5|presence|C0|appraisal\endcsname{100.0}
\expandafter\def\csname cvhi@g1.TPR_calibrated|audioseal_streaming_a0.5|presence|C0|appraisal\endcsname{100.0}
\expandafter\def\csname cvn@g1.TPR_calibrated|audioseal_streaming_a0.5|presence|C0|appraisal\endcsname{300}
\expandafter\def\csname cvd@g1.TPR_calibrated|audioseal_streaming_a0.5|presence|C0|appraisal\endcsname{300}
\expandafter\def\csname cv@g1.TPR_calibrated|audioseal_streaming_a0.5|presence|C0|calibration\endcsname{1}
\expandafter\def\csname cvlo@g1.TPR_calibrated|audioseal_streaming_a0.5|presence|C0|calibration\endcsname{100.0}
\expandafter\def\csname cvhi@g1.TPR_calibrated|audioseal_streaming_a0.5|presence|C0|calibration\endcsname{100.0}
\expandafter\def\csname cvn@g1.TPR_calibrated|audioseal_streaming_a0.5|presence|C0|calibration\endcsname{300}
\expandafter\def\csname cvd@g1.TPR_calibrated|audioseal_streaming_a0.5|presence|C0|calibration\endcsname{300}
\expandafter\def\csname cv@g1.TPR_calibrated|audioseal_streaming_a0.5|presence|P1+A|appraisal\endcsname{0.0033}
\expandafter\def\csname cvlo@g1.TPR_calibrated|audioseal_streaming_a0.5|presence|P1+A|appraisal\endcsname{0.0}
\expandafter\def\csname cvhi@g1.TPR_calibrated|audioseal_streaming_a0.5|presence|P1+A|appraisal\endcsname{1.0}
\expandafter\def\csname cvn@g1.TPR_calibrated|audioseal_streaming_a0.5|presence|P1+A|appraisal\endcsname{1}
\expandafter\def\csname cvd@g1.TPR_calibrated|audioseal_streaming_a0.5|presence|P1+A|appraisal\endcsname{300}
\expandafter\def\csname cv@g1.TPR_calibrated|audioseal_streaming_a0.5|presence|P1+A|calibration\endcsname{0}
\expandafter\def\csname cvlo@g1.TPR_calibrated|audioseal_streaming_a0.5|presence|P1+A|calibration\endcsname{0.0}
\expandafter\def\csname cvhi@g1.TPR_calibrated|audioseal_streaming_a0.5|presence|P1+A|calibration\endcsname{0.0}
\expandafter\def\csname cvn@g1.TPR_calibrated|audioseal_streaming_a0.5|presence|P1+A|calibration\endcsname{0}
\expandafter\def\csname cvd@g1.TPR_calibrated|audioseal_streaming_a0.5|presence|P1+A|calibration\endcsname{300}
\expandafter\def\csname cv@g1.TPR_calibrated|audioseal_streaming_a0.5|presence|P1|appraisal\endcsname{0}
\expandafter\def\csname cvlo@g1.TPR_calibrated|audioseal_streaming_a0.5|presence|P1|appraisal\endcsname{0.0}
\expandafter\def\csname cvhi@g1.TPR_calibrated|audioseal_streaming_a0.5|presence|P1|appraisal\endcsname{0.0}
\expandafter\def\csname cvn@g1.TPR_calibrated|audioseal_streaming_a0.5|presence|P1|appraisal\endcsname{0}
\expandafter\def\csname cvd@g1.TPR_calibrated|audioseal_streaming_a0.5|presence|P1|appraisal\endcsname{300}
\expandafter\def\csname cv@g1.TPR_calibrated|audioseal_streaming_a0.5|presence|P1|calibration\endcsname{0}
\expandafter\def\csname cvlo@g1.TPR_calibrated|audioseal_streaming_a0.5|presence|P1|calibration\endcsname{0.0}
\expandafter\def\csname cvhi@g1.TPR_calibrated|audioseal_streaming_a0.5|presence|P1|calibration\endcsname{0.0}
\expandafter\def\csname cvn@g1.TPR_calibrated|audioseal_streaming_a0.5|presence|P1|calibration\endcsname{0}
\expandafter\def\csname cvd@g1.TPR_calibrated|audioseal_streaming_a0.5|presence|P1|calibration\endcsname{300}
\expandafter\def\csname cv@g1.TPR_calibrated|audioseal_streaming_a0.5|presence|P2+A|appraisal\endcsname{0}
\expandafter\def\csname cvlo@g1.TPR_calibrated|audioseal_streaming_a0.5|presence|P2+A|appraisal\endcsname{0.0}
\expandafter\def\csname cvhi@g1.TPR_calibrated|audioseal_streaming_a0.5|presence|P2+A|appraisal\endcsname{0.0}
\expandafter\def\csname cvn@g1.TPR_calibrated|audioseal_streaming_a0.5|presence|P2+A|appraisal\endcsname{0}
\expandafter\def\csname cvd@g1.TPR_calibrated|audioseal_streaming_a0.5|presence|P2+A|appraisal\endcsname{300}
\expandafter\def\csname cv@g1.TPR_calibrated|audioseal_streaming_a0.5|presence|P2+A|calibration\endcsname{0}
\expandafter\def\csname cvlo@g1.TPR_calibrated|audioseal_streaming_a0.5|presence|P2+A|calibration\endcsname{0.0}
\expandafter\def\csname cvhi@g1.TPR_calibrated|audioseal_streaming_a0.5|presence|P2+A|calibration\endcsname{0.0}
\expandafter\def\csname cvn@g1.TPR_calibrated|audioseal_streaming_a0.5|presence|P2+A|calibration\endcsname{0}
\expandafter\def\csname cvd@g1.TPR_calibrated|audioseal_streaming_a0.5|presence|P2+A|calibration\endcsname{300}
\expandafter\def\csname cv@g1.TPR_calibrated|audioseal_streaming_a0.5|presence|P2|appraisal\endcsname{0.263}
\expandafter\def\csname cvlo@g1.TPR_calibrated|audioseal_streaming_a0.5|presence|P2|appraisal\endcsname{20.0}
\expandafter\def\csname cvhi@g1.TPR_calibrated|audioseal_streaming_a0.5|presence|P2|appraisal\endcsname{33.3}
\expandafter\def\csname cvn@g1.TPR_calibrated|audioseal_streaming_a0.5|presence|P2|appraisal\endcsname{79}
\expandafter\def\csname cvd@g1.TPR_calibrated|audioseal_streaming_a0.5|presence|P2|appraisal\endcsname{300}
\expandafter\def\csname cv@g1.TPR_calibrated|audioseal_streaming_a0.5|presence|P2|calibration\endcsname{0.357}
\expandafter\def\csname cvlo@g1.TPR_calibrated|audioseal_streaming_a0.5|presence|P2|calibration\endcsname{28.1}
\expandafter\def\csname cvhi@g1.TPR_calibrated|audioseal_streaming_a0.5|presence|P2|calibration\endcsname{43.6}
\expandafter\def\csname cvn@g1.TPR_calibrated|audioseal_streaming_a0.5|presence|P2|calibration\endcsname{107}
\expandafter\def\csname cvd@g1.TPR_calibrated|audioseal_streaming_a0.5|presence|P2|calibration\endcsname{300}
\expandafter\def\csname cv@g1.TPR_calibrated|audioseal_streaming_a0.5|presence|P3+A|appraisal\endcsname{0}
\expandafter\def\csname cvlo@g1.TPR_calibrated|audioseal_streaming_a0.5|presence|P3+A|appraisal\endcsname{0.0}
\expandafter\def\csname cvhi@g1.TPR_calibrated|audioseal_streaming_a0.5|presence|P3+A|appraisal\endcsname{0.0}
\expandafter\def\csname cvn@g1.TPR_calibrated|audioseal_streaming_a0.5|presence|P3+A|appraisal\endcsname{0}
\expandafter\def\csname cvd@g1.TPR_calibrated|audioseal_streaming_a0.5|presence|P3+A|appraisal\endcsname{300}
\expandafter\def\csname cv@g1.TPR_calibrated|audioseal_streaming_a0.5|presence|P3+A|calibration\endcsname{0.0033}
\expandafter\def\csname cvlo@g1.TPR_calibrated|audioseal_streaming_a0.5|presence|P3+A|calibration\endcsname{0.0}
\expandafter\def\csname cvhi@g1.TPR_calibrated|audioseal_streaming_a0.5|presence|P3+A|calibration\endcsname{1.0}
\expandafter\def\csname cvn@g1.TPR_calibrated|audioseal_streaming_a0.5|presence|P3+A|calibration\endcsname{1}
\expandafter\def\csname cvd@g1.TPR_calibrated|audioseal_streaming_a0.5|presence|P3+A|calibration\endcsname{300}
\expandafter\def\csname cv@g1.TPR_calibrated|audioseal_streaming_a0.5|presence|P3|appraisal\endcsname{0}
\expandafter\def\csname cvlo@g1.TPR_calibrated|audioseal_streaming_a0.5|presence|P3|appraisal\endcsname{0.0}
\expandafter\def\csname cvhi@g1.TPR_calibrated|audioseal_streaming_a0.5|presence|P3|appraisal\endcsname{0.0}
\expandafter\def\csname cvn@g1.TPR_calibrated|audioseal_streaming_a0.5|presence|P3|appraisal\endcsname{0}
\expandafter\def\csname cvd@g1.TPR_calibrated|audioseal_streaming_a0.5|presence|P3|appraisal\endcsname{300}
\expandafter\def\csname cv@g1.TPR_calibrated|audioseal_streaming_a0.5|presence|P3|calibration\endcsname{0}
\expandafter\def\csname cvlo@g1.TPR_calibrated|audioseal_streaming_a0.5|presence|P3|calibration\endcsname{0.0}
\expandafter\def\csname cvhi@g1.TPR_calibrated|audioseal_streaming_a0.5|presence|P3|calibration\endcsname{0.0}
\expandafter\def\csname cvn@g1.TPR_calibrated|audioseal_streaming_a0.5|presence|P3|calibration\endcsname{0}
\expandafter\def\csname cvd@g1.TPR_calibrated|audioseal_streaming_a0.5|presence|P3|calibration\endcsname{300}
\expandafter\def\csname cv@g1.TPR_calibrated|audioseal_streaming_a0.5|presence|P4a+A|appraisal\endcsname{0.0033}
\expandafter\def\csname cvlo@g1.TPR_calibrated|audioseal_streaming_a0.5|presence|P4a+A|appraisal\endcsname{0.0}
\expandafter\def\csname cvhi@g1.TPR_calibrated|audioseal_streaming_a0.5|presence|P4a+A|appraisal\endcsname{1.0}
\expandafter\def\csname cvn@g1.TPR_calibrated|audioseal_streaming_a0.5|presence|P4a+A|appraisal\endcsname{1}
\expandafter\def\csname cvd@g1.TPR_calibrated|audioseal_streaming_a0.5|presence|P4a+A|appraisal\endcsname{300}
\expandafter\def\csname cv@g1.TPR_calibrated|audioseal_streaming_a0.5|presence|P4a+A|calibration\endcsname{0.0033}
\expandafter\def\csname cvlo@g1.TPR_calibrated|audioseal_streaming_a0.5|presence|P4a+A|calibration\endcsname{0.0}
\expandafter\def\csname cvhi@g1.TPR_calibrated|audioseal_streaming_a0.5|presence|P4a+A|calibration\endcsname{1.0}
\expandafter\def\csname cvn@g1.TPR_calibrated|audioseal_streaming_a0.5|presence|P4a+A|calibration\endcsname{1}
\expandafter\def\csname cvd@g1.TPR_calibrated|audioseal_streaming_a0.5|presence|P4a+A|calibration\endcsname{300}
\expandafter\def\csname cv@g1.TPR_calibrated|audioseal_streaming_a0.5|presence|P4a|appraisal\endcsname{0}
\expandafter\def\csname cvlo@g1.TPR_calibrated|audioseal_streaming_a0.5|presence|P4a|appraisal\endcsname{0.0}
\expandafter\def\csname cvhi@g1.TPR_calibrated|audioseal_streaming_a0.5|presence|P4a|appraisal\endcsname{0.0}
\expandafter\def\csname cvn@g1.TPR_calibrated|audioseal_streaming_a0.5|presence|P4a|appraisal\endcsname{0}
\expandafter\def\csname cvd@g1.TPR_calibrated|audioseal_streaming_a0.5|presence|P4a|appraisal\endcsname{300}
\expandafter\def\csname cv@g1.TPR_calibrated|audioseal_streaming_a0.5|presence|P4a|calibration\endcsname{0}
\expandafter\def\csname cvlo@g1.TPR_calibrated|audioseal_streaming_a0.5|presence|P4a|calibration\endcsname{0.0}
\expandafter\def\csname cvhi@g1.TPR_calibrated|audioseal_streaming_a0.5|presence|P4a|calibration\endcsname{0.0}
\expandafter\def\csname cvn@g1.TPR_calibrated|audioseal_streaming_a0.5|presence|P4a|calibration\endcsname{0}
\expandafter\def\csname cvd@g1.TPR_calibrated|audioseal_streaming_a0.5|presence|P4a|calibration\endcsname{300}
\expandafter\def\csname cv@g1.TPR_calibrated|audioseal_streaming|payload16|C0|appraisal\endcsname{1}
\expandafter\def\csname cvlo@g1.TPR_calibrated|audioseal_streaming|payload16|C0|appraisal\endcsname{100.0}
\expandafter\def\csname cvhi@g1.TPR_calibrated|audioseal_streaming|payload16|C0|appraisal\endcsname{100.0}
\expandafter\def\csname cvn@g1.TPR_calibrated|audioseal_streaming|payload16|C0|appraisal\endcsname{300}
\expandafter\def\csname cvd@g1.TPR_calibrated|audioseal_streaming|payload16|C0|appraisal\endcsname{300}
\expandafter\def\csname cv@g1.TPR_calibrated|audioseal_streaming|payload16|C0|calibration\endcsname{1}
\expandafter\def\csname cvlo@g1.TPR_calibrated|audioseal_streaming|payload16|C0|calibration\endcsname{100.0}
\expandafter\def\csname cvhi@g1.TPR_calibrated|audioseal_streaming|payload16|C0|calibration\endcsname{100.0}
\expandafter\def\csname cvn@g1.TPR_calibrated|audioseal_streaming|payload16|C0|calibration\endcsname{300}
\expandafter\def\csname cvd@g1.TPR_calibrated|audioseal_streaming|payload16|C0|calibration\endcsname{300}
\expandafter\def\csname cv@g1.TPR_calibrated|audioseal_streaming|payload16|P1+A|appraisal\endcsname{0}
\expandafter\def\csname cvlo@g1.TPR_calibrated|audioseal_streaming|payload16|P1+A|appraisal\endcsname{0.0}
\expandafter\def\csname cvhi@g1.TPR_calibrated|audioseal_streaming|payload16|P1+A|appraisal\endcsname{0.0}
\expandafter\def\csname cvn@g1.TPR_calibrated|audioseal_streaming|payload16|P1+A|appraisal\endcsname{0}
\expandafter\def\csname cvd@g1.TPR_calibrated|audioseal_streaming|payload16|P1+A|appraisal\endcsname{300}
\expandafter\def\csname cv@g1.TPR_calibrated|audioseal_streaming|payload16|P1+A|calibration\endcsname{0}
\expandafter\def\csname cvlo@g1.TPR_calibrated|audioseal_streaming|payload16|P1+A|calibration\endcsname{0.0}
\expandafter\def\csname cvhi@g1.TPR_calibrated|audioseal_streaming|payload16|P1+A|calibration\endcsname{0.0}
\expandafter\def\csname cvn@g1.TPR_calibrated|audioseal_streaming|payload16|P1+A|calibration\endcsname{0}
\expandafter\def\csname cvd@g1.TPR_calibrated|audioseal_streaming|payload16|P1+A|calibration\endcsname{300}
\expandafter\def\csname cv@g1.TPR_calibrated|audioseal_streaming|payload16|P1|appraisal\endcsname{0.0033}
\expandafter\def\csname cvlo@g1.TPR_calibrated|audioseal_streaming|payload16|P1|appraisal\endcsname{0.0}
\expandafter\def\csname cvhi@g1.TPR_calibrated|audioseal_streaming|payload16|P1|appraisal\endcsname{1.0}
\expandafter\def\csname cvn@g1.TPR_calibrated|audioseal_streaming|payload16|P1|appraisal\endcsname{1}
\expandafter\def\csname cvd@g1.TPR_calibrated|audioseal_streaming|payload16|P1|appraisal\endcsname{300}
\expandafter\def\csname cv@g1.TPR_calibrated|audioseal_streaming|payload16|P1|calibration\endcsname{0}
\expandafter\def\csname cvlo@g1.TPR_calibrated|audioseal_streaming|payload16|P1|calibration\endcsname{0.0}
\expandafter\def\csname cvhi@g1.TPR_calibrated|audioseal_streaming|payload16|P1|calibration\endcsname{0.0}
\expandafter\def\csname cvn@g1.TPR_calibrated|audioseal_streaming|payload16|P1|calibration\endcsname{0}
\expandafter\def\csname cvd@g1.TPR_calibrated|audioseal_streaming|payload16|P1|calibration\endcsname{300}
\expandafter\def\csname cv@g1.TPR_calibrated|audioseal_streaming|payload16|P2+A|appraisal\endcsname{0}
\expandafter\def\csname cvlo@g1.TPR_calibrated|audioseal_streaming|payload16|P2+A|appraisal\endcsname{0.0}
\expandafter\def\csname cvhi@g1.TPR_calibrated|audioseal_streaming|payload16|P2+A|appraisal\endcsname{0.0}
\expandafter\def\csname cvn@g1.TPR_calibrated|audioseal_streaming|payload16|P2+A|appraisal\endcsname{0}
\expandafter\def\csname cvd@g1.TPR_calibrated|audioseal_streaming|payload16|P2+A|appraisal\endcsname{300}
\expandafter\def\csname cv@g1.TPR_calibrated|audioseal_streaming|payload16|P2+A|calibration\endcsname{0}
\expandafter\def\csname cvlo@g1.TPR_calibrated|audioseal_streaming|payload16|P2+A|calibration\endcsname{0.0}
\expandafter\def\csname cvhi@g1.TPR_calibrated|audioseal_streaming|payload16|P2+A|calibration\endcsname{0.0}
\expandafter\def\csname cvn@g1.TPR_calibrated|audioseal_streaming|payload16|P2+A|calibration\endcsname{0}
\expandafter\def\csname cvd@g1.TPR_calibrated|audioseal_streaming|payload16|P2+A|calibration\endcsname{300}
\expandafter\def\csname cv@g1.TPR_calibrated|audioseal_streaming|payload16|P2|appraisal\endcsname{0.663}
\expandafter\def\csname cvlo@g1.TPR_calibrated|audioseal_streaming|payload16|P2|appraisal\endcsname{59.9}
\expandafter\def\csname cvhi@g1.TPR_calibrated|audioseal_streaming|payload16|P2|appraisal\endcsname{72.1}
\expandafter\def\csname cvn@g1.TPR_calibrated|audioseal_streaming|payload16|P2|appraisal\endcsname{199}
\expandafter\def\csname cvd@g1.TPR_calibrated|audioseal_streaming|payload16|P2|appraisal\endcsname{300}
\expandafter\def\csname cv@g1.TPR_calibrated|audioseal_streaming|payload16|P2|calibration\endcsname{0.673}
\expandafter\def\csname cvlo@g1.TPR_calibrated|audioseal_streaming|payload16|P2|calibration\endcsname{61.0}
\expandafter\def\csname cvhi@g1.TPR_calibrated|audioseal_streaming|payload16|P2|calibration\endcsname{73.2}
\expandafter\def\csname cvn@g1.TPR_calibrated|audioseal_streaming|payload16|P2|calibration\endcsname{202}
\expandafter\def\csname cvd@g1.TPR_calibrated|audioseal_streaming|payload16|P2|calibration\endcsname{300}
\expandafter\def\csname cv@g1.TPR_calibrated|audioseal_streaming|payload16|P3+A|appraisal\endcsname{0}
\expandafter\def\csname cvlo@g1.TPR_calibrated|audioseal_streaming|payload16|P3+A|appraisal\endcsname{0.0}
\expandafter\def\csname cvhi@g1.TPR_calibrated|audioseal_streaming|payload16|P3+A|appraisal\endcsname{0.0}
\expandafter\def\csname cvn@g1.TPR_calibrated|audioseal_streaming|payload16|P3+A|appraisal\endcsname{0}
\expandafter\def\csname cvd@g1.TPR_calibrated|audioseal_streaming|payload16|P3+A|appraisal\endcsname{300}
\expandafter\def\csname cv@g1.TPR_calibrated|audioseal_streaming|payload16|P3+A|calibration\endcsname{0}
\expandafter\def\csname cvlo@g1.TPR_calibrated|audioseal_streaming|payload16|P3+A|calibration\endcsname{0.0}
\expandafter\def\csname cvhi@g1.TPR_calibrated|audioseal_streaming|payload16|P3+A|calibration\endcsname{0.0}
\expandafter\def\csname cvn@g1.TPR_calibrated|audioseal_streaming|payload16|P3+A|calibration\endcsname{0}
\expandafter\def\csname cvd@g1.TPR_calibrated|audioseal_streaming|payload16|P3+A|calibration\endcsname{300}
\expandafter\def\csname cv@g1.TPR_calibrated|audioseal_streaming|payload16|P3|appraisal\endcsname{0}
\expandafter\def\csname cvlo@g1.TPR_calibrated|audioseal_streaming|payload16|P3|appraisal\endcsname{0.0}
\expandafter\def\csname cvhi@g1.TPR_calibrated|audioseal_streaming|payload16|P3|appraisal\endcsname{0.0}
\expandafter\def\csname cvn@g1.TPR_calibrated|audioseal_streaming|payload16|P3|appraisal\endcsname{0}
\expandafter\def\csname cvd@g1.TPR_calibrated|audioseal_streaming|payload16|P3|appraisal\endcsname{300}
\expandafter\def\csname cv@g1.TPR_calibrated|audioseal_streaming|payload16|P3|calibration\endcsname{0}
\expandafter\def\csname cvlo@g1.TPR_calibrated|audioseal_streaming|payload16|P3|calibration\endcsname{0.0}
\expandafter\def\csname cvhi@g1.TPR_calibrated|audioseal_streaming|payload16|P3|calibration\endcsname{0.0}
\expandafter\def\csname cvn@g1.TPR_calibrated|audioseal_streaming|payload16|P3|calibration\endcsname{0}
\expandafter\def\csname cvd@g1.TPR_calibrated|audioseal_streaming|payload16|P3|calibration\endcsname{300}
\expandafter\def\csname cv@g1.TPR_calibrated|audioseal_streaming|payload16|P4a+A|appraisal\endcsname{0}
\expandafter\def\csname cvlo@g1.TPR_calibrated|audioseal_streaming|payload16|P4a+A|appraisal\endcsname{0.0}
\expandafter\def\csname cvhi@g1.TPR_calibrated|audioseal_streaming|payload16|P4a+A|appraisal\endcsname{0.0}
\expandafter\def\csname cvn@g1.TPR_calibrated|audioseal_streaming|payload16|P4a+A|appraisal\endcsname{0}
\expandafter\def\csname cvd@g1.TPR_calibrated|audioseal_streaming|payload16|P4a+A|appraisal\endcsname{300}
\expandafter\def\csname cv@g1.TPR_calibrated|audioseal_streaming|payload16|P4a+A|calibration\endcsname{0}
\expandafter\def\csname cvlo@g1.TPR_calibrated|audioseal_streaming|payload16|P4a+A|calibration\endcsname{0.0}
\expandafter\def\csname cvhi@g1.TPR_calibrated|audioseal_streaming|payload16|P4a+A|calibration\endcsname{0.0}
\expandafter\def\csname cvn@g1.TPR_calibrated|audioseal_streaming|payload16|P4a+A|calibration\endcsname{0}
\expandafter\def\csname cvd@g1.TPR_calibrated|audioseal_streaming|payload16|P4a+A|calibration\endcsname{300}
\expandafter\def\csname cv@g1.TPR_calibrated|audioseal_streaming|payload16|P4a|appraisal\endcsname{0}
\expandafter\def\csname cvlo@g1.TPR_calibrated|audioseal_streaming|payload16|P4a|appraisal\endcsname{0.0}
\expandafter\def\csname cvhi@g1.TPR_calibrated|audioseal_streaming|payload16|P4a|appraisal\endcsname{0.0}
\expandafter\def\csname cvn@g1.TPR_calibrated|audioseal_streaming|payload16|P4a|appraisal\endcsname{0}
\expandafter\def\csname cvd@g1.TPR_calibrated|audioseal_streaming|payload16|P4a|appraisal\endcsname{300}
\expandafter\def\csname cv@g1.TPR_calibrated|audioseal_streaming|payload16|P4a|calibration\endcsname{0}
\expandafter\def\csname cvlo@g1.TPR_calibrated|audioseal_streaming|payload16|P4a|calibration\endcsname{0.0}
\expandafter\def\csname cvhi@g1.TPR_calibrated|audioseal_streaming|payload16|P4a|calibration\endcsname{0.0}
\expandafter\def\csname cvn@g1.TPR_calibrated|audioseal_streaming|payload16|P4a|calibration\endcsname{0}
\expandafter\def\csname cvd@g1.TPR_calibrated|audioseal_streaming|payload16|P4a|calibration\endcsname{300}
\expandafter\def\csname cv@g1.TPR_calibrated|audioseal_streaming|presence|C0|appraisal\endcsname{1}
\expandafter\def\csname cvlo@g1.TPR_calibrated|audioseal_streaming|presence|C0|appraisal\endcsname{100.0}
\expandafter\def\csname cvhi@g1.TPR_calibrated|audioseal_streaming|presence|C0|appraisal\endcsname{100.0}
\expandafter\def\csname cvn@g1.TPR_calibrated|audioseal_streaming|presence|C0|appraisal\endcsname{300}
\expandafter\def\csname cvd@g1.TPR_calibrated|audioseal_streaming|presence|C0|appraisal\endcsname{300}
\expandafter\def\csname cv@g1.TPR_calibrated|audioseal_streaming|presence|C0|calibration\endcsname{1}
\expandafter\def\csname cvlo@g1.TPR_calibrated|audioseal_streaming|presence|C0|calibration\endcsname{100.0}
\expandafter\def\csname cvhi@g1.TPR_calibrated|audioseal_streaming|presence|C0|calibration\endcsname{100.0}
\expandafter\def\csname cvn@g1.TPR_calibrated|audioseal_streaming|presence|C0|calibration\endcsname{300}
\expandafter\def\csname cvd@g1.TPR_calibrated|audioseal_streaming|presence|C0|calibration\endcsname{300}
\expandafter\def\csname cv@g1.TPR_calibrated|audioseal_streaming|presence|P1+A|appraisal\endcsname{0}
\expandafter\def\csname cvlo@g1.TPR_calibrated|audioseal_streaming|presence|P1+A|appraisal\endcsname{0.0}
\expandafter\def\csname cvhi@g1.TPR_calibrated|audioseal_streaming|presence|P1+A|appraisal\endcsname{0.0}
\expandafter\def\csname cvn@g1.TPR_calibrated|audioseal_streaming|presence|P1+A|appraisal\endcsname{0}
\expandafter\def\csname cvd@g1.TPR_calibrated|audioseal_streaming|presence|P1+A|appraisal\endcsname{300}
\expandafter\def\csname cv@g1.TPR_calibrated|audioseal_streaming|presence|P1+A|calibration\endcsname{0.0067}
\expandafter\def\csname cvlo@g1.TPR_calibrated|audioseal_streaming|presence|P1+A|calibration\endcsname{0.0}
\expandafter\def\csname cvhi@g1.TPR_calibrated|audioseal_streaming|presence|P1+A|calibration\endcsname{1.7}
\expandafter\def\csname cvn@g1.TPR_calibrated|audioseal_streaming|presence|P1+A|calibration\endcsname{2}
\expandafter\def\csname cvd@g1.TPR_calibrated|audioseal_streaming|presence|P1+A|calibration\endcsname{300}
\expandafter\def\csname cv@g1.TPR_calibrated|audioseal_streaming|presence|P1|appraisal\endcsname{0.01}
\expandafter\def\csname cvlo@g1.TPR_calibrated|audioseal_streaming|presence|P1|appraisal\endcsname{0.0}
\expandafter\def\csname cvhi@g1.TPR_calibrated|audioseal_streaming|presence|P1|appraisal\endcsname{2.3}
\expandafter\def\csname cvn@g1.TPR_calibrated|audioseal_streaming|presence|P1|appraisal\endcsname{3}
\expandafter\def\csname cvd@g1.TPR_calibrated|audioseal_streaming|presence|P1|appraisal\endcsname{300}
\expandafter\def\csname cv@g1.TPR_calibrated|audioseal_streaming|presence|P1|calibration\endcsname{0.0233}
\expandafter\def\csname cvlo@g1.TPR_calibrated|audioseal_streaming|presence|P1|calibration\endcsname{0.7}
\expandafter\def\csname cvhi@g1.TPR_calibrated|audioseal_streaming|presence|P1|calibration\endcsname{4.0}
\expandafter\def\csname cvn@g1.TPR_calibrated|audioseal_streaming|presence|P1|calibration\endcsname{7}
\expandafter\def\csname cvd@g1.TPR_calibrated|audioseal_streaming|presence|P1|calibration\endcsname{300}
\expandafter\def\csname cv@g1.TPR_calibrated|audioseal_streaming|presence|P2+A|appraisal\endcsname{0}
\expandafter\def\csname cvlo@g1.TPR_calibrated|audioseal_streaming|presence|P2+A|appraisal\endcsname{0.0}
\expandafter\def\csname cvhi@g1.TPR_calibrated|audioseal_streaming|presence|P2+A|appraisal\endcsname{0.0}
\expandafter\def\csname cvn@g1.TPR_calibrated|audioseal_streaming|presence|P2+A|appraisal\endcsname{0}
\expandafter\def\csname cvd@g1.TPR_calibrated|audioseal_streaming|presence|P2+A|appraisal\endcsname{300}
\expandafter\def\csname cv@g1.TPR_calibrated|audioseal_streaming|presence|P2+A|calibration\endcsname{0}
\expandafter\def\csname cvlo@g1.TPR_calibrated|audioseal_streaming|presence|P2+A|calibration\endcsname{0.0}
\expandafter\def\csname cvhi@g1.TPR_calibrated|audioseal_streaming|presence|P2+A|calibration\endcsname{0.0}
\expandafter\def\csname cvn@g1.TPR_calibrated|audioseal_streaming|presence|P2+A|calibration\endcsname{0}
\expandafter\def\csname cvd@g1.TPR_calibrated|audioseal_streaming|presence|P2+A|calibration\endcsname{300}
\expandafter\def\csname cv@g1.TPR_calibrated|audioseal_streaming|presence|P2|appraisal\endcsname{1}
\expandafter\def\csname cvlo@g1.TPR_calibrated|audioseal_streaming|presence|P2|appraisal\endcsname{100.0}
\expandafter\def\csname cvhi@g1.TPR_calibrated|audioseal_streaming|presence|P2|appraisal\endcsname{100.0}
\expandafter\def\csname cvn@g1.TPR_calibrated|audioseal_streaming|presence|P2|appraisal\endcsname{300}
\expandafter\def\csname cvd@g1.TPR_calibrated|audioseal_streaming|presence|P2|appraisal\endcsname{300}
\expandafter\def\csname cv@g1.TPR_calibrated|audioseal_streaming|presence|P2|calibration\endcsname{0.997}
\expandafter\def\csname cvlo@g1.TPR_calibrated|audioseal_streaming|presence|P2|calibration\endcsname{99.0}
\expandafter\def\csname cvhi@g1.TPR_calibrated|audioseal_streaming|presence|P2|calibration\endcsname{100.0}
\expandafter\def\csname cvn@g1.TPR_calibrated|audioseal_streaming|presence|P2|calibration\endcsname{299}
\expandafter\def\csname cvd@g1.TPR_calibrated|audioseal_streaming|presence|P2|calibration\endcsname{300}
\expandafter\def\csname cv@g1.TPR_calibrated|audioseal_streaming|presence|P3+A|appraisal\endcsname{0}
\expandafter\def\csname cvlo@g1.TPR_calibrated|audioseal_streaming|presence|P3+A|appraisal\endcsname{0.0}
\expandafter\def\csname cvhi@g1.TPR_calibrated|audioseal_streaming|presence|P3+A|appraisal\endcsname{0.0}
\expandafter\def\csname cvn@g1.TPR_calibrated|audioseal_streaming|presence|P3+A|appraisal\endcsname{0}
\expandafter\def\csname cvd@g1.TPR_calibrated|audioseal_streaming|presence|P3+A|appraisal\endcsname{300}
\expandafter\def\csname cv@g1.TPR_calibrated|audioseal_streaming|presence|P3+A|calibration\endcsname{0}
\expandafter\def\csname cvlo@g1.TPR_calibrated|audioseal_streaming|presence|P3+A|calibration\endcsname{0.0}
\expandafter\def\csname cvhi@g1.TPR_calibrated|audioseal_streaming|presence|P3+A|calibration\endcsname{0.0}
\expandafter\def\csname cvn@g1.TPR_calibrated|audioseal_streaming|presence|P3+A|calibration\endcsname{0}
\expandafter\def\csname cvd@g1.TPR_calibrated|audioseal_streaming|presence|P3+A|calibration\endcsname{300}
\expandafter\def\csname cv@g1.TPR_calibrated|audioseal_streaming|presence|P3|appraisal\endcsname{0}
\expandafter\def\csname cvlo@g1.TPR_calibrated|audioseal_streaming|presence|P3|appraisal\endcsname{0.0}
\expandafter\def\csname cvhi@g1.TPR_calibrated|audioseal_streaming|presence|P3|appraisal\endcsname{0.0}
\expandafter\def\csname cvn@g1.TPR_calibrated|audioseal_streaming|presence|P3|appraisal\endcsname{0}
\expandafter\def\csname cvd@g1.TPR_calibrated|audioseal_streaming|presence|P3|appraisal\endcsname{300}
\expandafter\def\csname cv@g1.TPR_calibrated|audioseal_streaming|presence|P3|calibration\endcsname{0}
\expandafter\def\csname cvlo@g1.TPR_calibrated|audioseal_streaming|presence|P3|calibration\endcsname{0.0}
\expandafter\def\csname cvhi@g1.TPR_calibrated|audioseal_streaming|presence|P3|calibration\endcsname{0.0}
\expandafter\def\csname cvn@g1.TPR_calibrated|audioseal_streaming|presence|P3|calibration\endcsname{0}
\expandafter\def\csname cvd@g1.TPR_calibrated|audioseal_streaming|presence|P3|calibration\endcsname{300}
\expandafter\def\csname cv@g1.TPR_calibrated|audioseal_streaming|presence|P4a+A|appraisal\endcsname{0}
\expandafter\def\csname cvlo@g1.TPR_calibrated|audioseal_streaming|presence|P4a+A|appraisal\endcsname{0.0}
\expandafter\def\csname cvhi@g1.TPR_calibrated|audioseal_streaming|presence|P4a+A|appraisal\endcsname{0.0}
\expandafter\def\csname cvn@g1.TPR_calibrated|audioseal_streaming|presence|P4a+A|appraisal\endcsname{0}
\expandafter\def\csname cvd@g1.TPR_calibrated|audioseal_streaming|presence|P4a+A|appraisal\endcsname{300}
\expandafter\def\csname cv@g1.TPR_calibrated|audioseal_streaming|presence|P4a+A|calibration\endcsname{0.0033}
\expandafter\def\csname cvlo@g1.TPR_calibrated|audioseal_streaming|presence|P4a+A|calibration\endcsname{0.0}
\expandafter\def\csname cvhi@g1.TPR_calibrated|audioseal_streaming|presence|P4a+A|calibration\endcsname{1.0}
\expandafter\def\csname cvn@g1.TPR_calibrated|audioseal_streaming|presence|P4a+A|calibration\endcsname{1}
\expandafter\def\csname cvd@g1.TPR_calibrated|audioseal_streaming|presence|P4a+A|calibration\endcsname{300}
\expandafter\def\csname cv@g1.TPR_calibrated|audioseal_streaming|presence|P4a|appraisal\endcsname{0}
\expandafter\def\csname cvlo@g1.TPR_calibrated|audioseal_streaming|presence|P4a|appraisal\endcsname{0.0}
\expandafter\def\csname cvhi@g1.TPR_calibrated|audioseal_streaming|presence|P4a|appraisal\endcsname{0.0}
\expandafter\def\csname cvn@g1.TPR_calibrated|audioseal_streaming|presence|P4a|appraisal\endcsname{0}
\expandafter\def\csname cvd@g1.TPR_calibrated|audioseal_streaming|presence|P4a|appraisal\endcsname{300}
\expandafter\def\csname cv@g1.TPR_calibrated|audioseal_streaming|presence|P4a|calibration\endcsname{0}
\expandafter\def\csname cvlo@g1.TPR_calibrated|audioseal_streaming|presence|P4a|calibration\endcsname{0.0}
\expandafter\def\csname cvhi@g1.TPR_calibrated|audioseal_streaming|presence|P4a|calibration\endcsname{0.0}
\expandafter\def\csname cvn@g1.TPR_calibrated|audioseal_streaming|presence|P4a|calibration\endcsname{0}
\expandafter\def\csname cvd@g1.TPR_calibrated|audioseal_streaming|presence|P4a|calibration\endcsname{300}
\expandafter\def\csname cv@g1.TPR_calibrated|aware_tol3|payload20|C0|appraisal\endcsname{1}
\expandafter\def\csname cvlo@g1.TPR_calibrated|aware_tol3|payload20|C0|appraisal\endcsname{100.0}
\expandafter\def\csname cvhi@g1.TPR_calibrated|aware_tol3|payload20|C0|appraisal\endcsname{100.0}
\expandafter\def\csname cvn@g1.TPR_calibrated|aware_tol3|payload20|C0|appraisal\endcsname{300}
\expandafter\def\csname cvd@g1.TPR_calibrated|aware_tol3|payload20|C0|appraisal\endcsname{300}
\expandafter\def\csname cv@g1.TPR_calibrated|aware_tol3|payload20|C0|calibration\endcsname{1}
\expandafter\def\csname cvlo@g1.TPR_calibrated|aware_tol3|payload20|C0|calibration\endcsname{100.0}
\expandafter\def\csname cvhi@g1.TPR_calibrated|aware_tol3|payload20|C0|calibration\endcsname{100.0}
\expandafter\def\csname cvn@g1.TPR_calibrated|aware_tol3|payload20|C0|calibration\endcsname{300}
\expandafter\def\csname cvd@g1.TPR_calibrated|aware_tol3|payload20|C0|calibration\endcsname{300}
\expandafter\def\csname cv@g1.TPR_calibrated|aware_tol3|payload20|P1+A|appraisal\endcsname{0.933}
\expandafter\def\csname cvlo@g1.TPR_calibrated|aware_tol3|payload20|P1+A|appraisal\endcsname{90.4}
\expandafter\def\csname cvhi@g1.TPR_calibrated|aware_tol3|payload20|P1+A|appraisal\endcsname{95.7}
\expandafter\def\csname cvn@g1.TPR_calibrated|aware_tol3|payload20|P1+A|appraisal\endcsname{280}
\expandafter\def\csname cvd@g1.TPR_calibrated|aware_tol3|payload20|P1+A|appraisal\endcsname{300}
\expandafter\def\csname cv@g1.TPR_calibrated|aware_tol3|payload20|P1+A|calibration\endcsname{0.913}
\expandafter\def\csname cvlo@g1.TPR_calibrated|aware_tol3|payload20|P1+A|calibration\endcsname{87.6}
\expandafter\def\csname cvhi@g1.TPR_calibrated|aware_tol3|payload20|P1+A|calibration\endcsname{94.7}
\expandafter\def\csname cvn@g1.TPR_calibrated|aware_tol3|payload20|P1+A|calibration\endcsname{274}
\expandafter\def\csname cvd@g1.TPR_calibrated|aware_tol3|payload20|P1+A|calibration\endcsname{300}
\expandafter\def\csname cv@g1.TPR_calibrated|aware_tol3|payload20|P1|appraisal\endcsname{0.943}
\expandafter\def\csname cvlo@g1.TPR_calibrated|aware_tol3|payload20|P1|appraisal\endcsname{91.9}
\expandafter\def\csname cvhi@g1.TPR_calibrated|aware_tol3|payload20|P1|appraisal\endcsname{96.7}
\expandafter\def\csname cvn@g1.TPR_calibrated|aware_tol3|payload20|P1|appraisal\endcsname{283}
\expandafter\def\csname cvd@g1.TPR_calibrated|aware_tol3|payload20|P1|appraisal\endcsname{300}
\expandafter\def\csname cv@g1.TPR_calibrated|aware_tol3|payload20|P1|calibration\endcsname{0.92}
\expandafter\def\csname cvlo@g1.TPR_calibrated|aware_tol3|payload20|P1|calibration\endcsname{88.9}
\expandafter\def\csname cvhi@g1.TPR_calibrated|aware_tol3|payload20|P1|calibration\endcsname{95.0}
\expandafter\def\csname cvn@g1.TPR_calibrated|aware_tol3|payload20|P1|calibration\endcsname{276}
\expandafter\def\csname cvd@g1.TPR_calibrated|aware_tol3|payload20|P1|calibration\endcsname{300}
\expandafter\def\csname cv@g1.TPR_calibrated|aware_tol3|payload20|P2+A|appraisal\endcsname{0.86}
\expandafter\def\csname cvlo@g1.TPR_calibrated|aware_tol3|payload20|P2+A|appraisal\endcsname{82.0}
\expandafter\def\csname cvhi@g1.TPR_calibrated|aware_tol3|payload20|P2+A|appraisal\endcsname{89.9}
\expandafter\def\csname cvn@g1.TPR_calibrated|aware_tol3|payload20|P2+A|appraisal\endcsname{258}
\expandafter\def\csname cvd@g1.TPR_calibrated|aware_tol3|payload20|P2+A|appraisal\endcsname{300}
\expandafter\def\csname cv@g1.TPR_calibrated|aware_tol3|payload20|P2+A|calibration\endcsname{0.85}
\expandafter\def\csname cvlo@g1.TPR_calibrated|aware_tol3|payload20|P2+A|calibration\endcsname{81.1}
\expandafter\def\csname cvhi@g1.TPR_calibrated|aware_tol3|payload20|P2+A|calibration\endcsname{88.9}
\expandafter\def\csname cvn@g1.TPR_calibrated|aware_tol3|payload20|P2+A|calibration\endcsname{255}
\expandafter\def\csname cvd@g1.TPR_calibrated|aware_tol3|payload20|P2+A|calibration\endcsname{300}
\expandafter\def\csname cv@g1.TPR_calibrated|aware_tol3|payload20|P2|appraisal\endcsname{0.897}
\expandafter\def\csname cvlo@g1.TPR_calibrated|aware_tol3|payload20|P2|appraisal\endcsname{86.4}
\expandafter\def\csname cvhi@g1.TPR_calibrated|aware_tol3|payload20|P2|appraisal\endcsname{92.7}
\expandafter\def\csname cvn@g1.TPR_calibrated|aware_tol3|payload20|P2|appraisal\endcsname{269}
\expandafter\def\csname cvd@g1.TPR_calibrated|aware_tol3|payload20|P2|appraisal\endcsname{300}
\expandafter\def\csname cv@g1.TPR_calibrated|aware_tol3|payload20|P2|calibration\endcsname{0.893}
\expandafter\def\csname cvlo@g1.TPR_calibrated|aware_tol3|payload20|P2|calibration\endcsname{85.6}
\expandafter\def\csname cvhi@g1.TPR_calibrated|aware_tol3|payload20|P2|calibration\endcsname{92.7}
\expandafter\def\csname cvn@g1.TPR_calibrated|aware_tol3|payload20|P2|calibration\endcsname{268}
\expandafter\def\csname cvd@g1.TPR_calibrated|aware_tol3|payload20|P2|calibration\endcsname{300}
\expandafter\def\csname cv@g1.TPR_calibrated|aware_tol3|payload20|P3+A|appraisal\endcsname{0.877}
\expandafter\def\csname cvlo@g1.TPR_calibrated|aware_tol3|payload20|P3+A|appraisal\endcsname{83.4}
\expandafter\def\csname cvhi@g1.TPR_calibrated|aware_tol3|payload20|P3+A|appraisal\endcsname{91.4}
\expandafter\def\csname cvn@g1.TPR_calibrated|aware_tol3|payload20|P3+A|appraisal\endcsname{263}
\expandafter\def\csname cvd@g1.TPR_calibrated|aware_tol3|payload20|P3+A|appraisal\endcsname{300}
\expandafter\def\csname cv@g1.TPR_calibrated|aware_tol3|payload20|P3+A|calibration\endcsname{0.83}
\expandafter\def\csname cvlo@g1.TPR_calibrated|aware_tol3|payload20|P3+A|calibration\endcsname{78.7}
\expandafter\def\csname cvhi@g1.TPR_calibrated|aware_tol3|payload20|P3+A|calibration\endcsname{87.3}
\expandafter\def\csname cvn@g1.TPR_calibrated|aware_tol3|payload20|P3+A|calibration\endcsname{249}
\expandafter\def\csname cvd@g1.TPR_calibrated|aware_tol3|payload20|P3+A|calibration\endcsname{300}
\expandafter\def\csname cv@g1.TPR_calibrated|aware_tol3|payload20|P3|appraisal\endcsname{0.95}
\expandafter\def\csname cvlo@g1.TPR_calibrated|aware_tol3|payload20|P3|appraisal\endcsname{92.0}
\expandafter\def\csname cvhi@g1.TPR_calibrated|aware_tol3|payload20|P3|appraisal\endcsname{97.4}
\expandafter\def\csname cvn@g1.TPR_calibrated|aware_tol3|payload20|P3|appraisal\endcsname{285}
\expandafter\def\csname cvd@g1.TPR_calibrated|aware_tol3|payload20|P3|appraisal\endcsname{300}
\expandafter\def\csname cv@g1.TPR_calibrated|aware_tol3|payload20|P3|calibration\endcsname{0.94}
\expandafter\def\csname cvlo@g1.TPR_calibrated|aware_tol3|payload20|P3|calibration\endcsname{91.2}
\expandafter\def\csname cvhi@g1.TPR_calibrated|aware_tol3|payload20|P3|calibration\endcsname{96.7}
\expandafter\def\csname cvn@g1.TPR_calibrated|aware_tol3|payload20|P3|calibration\endcsname{282}
\expandafter\def\csname cvd@g1.TPR_calibrated|aware_tol3|payload20|P3|calibration\endcsname{300}
\expandafter\def\csname cv@g1.TPR_calibrated|aware_tol3|payload20|P4a+A|appraisal\endcsname{0.53}
\expandafter\def\csname cvlo@g1.TPR_calibrated|aware_tol3|payload20|P4a+A|appraisal\endcsname{46.5}
\expandafter\def\csname cvhi@g1.TPR_calibrated|aware_tol3|payload20|P4a+A|appraisal\endcsname{59.3}
\expandafter\def\csname cvn@g1.TPR_calibrated|aware_tol3|payload20|P4a+A|appraisal\endcsname{159}
\expandafter\def\csname cvd@g1.TPR_calibrated|aware_tol3|payload20|P4a+A|appraisal\endcsname{300}
\expandafter\def\csname cv@g1.TPR_calibrated|aware_tol3|payload20|P4a+A|calibration\endcsname{0.49}
\expandafter\def\csname cvlo@g1.TPR_calibrated|aware_tol3|payload20|P4a+A|calibration\endcsname{42.3}
\expandafter\def\csname cvhi@g1.TPR_calibrated|aware_tol3|payload20|P4a+A|calibration\endcsname{55.5}
\expandafter\def\csname cvn@g1.TPR_calibrated|aware_tol3|payload20|P4a+A|calibration\endcsname{147}
\expandafter\def\csname cvd@g1.TPR_calibrated|aware_tol3|payload20|P4a+A|calibration\endcsname{300}
\expandafter\def\csname cv@g1.TPR_calibrated|aware_tol3|payload20|P4a|appraisal\endcsname{0.653}
\expandafter\def\csname cvlo@g1.TPR_calibrated|aware_tol3|payload20|P4a|appraisal\endcsname{59.3}
\expandafter\def\csname cvhi@g1.TPR_calibrated|aware_tol3|payload20|P4a|appraisal\endcsname{71.0}
\expandafter\def\csname cvn@g1.TPR_calibrated|aware_tol3|payload20|P4a|appraisal\endcsname{196}
\expandafter\def\csname cvd@g1.TPR_calibrated|aware_tol3|payload20|P4a|appraisal\endcsname{300}
\expandafter\def\csname cv@g1.TPR_calibrated|aware_tol3|payload20|P4a|calibration\endcsname{0.61}
\expandafter\def\csname cvlo@g1.TPR_calibrated|aware_tol3|payload20|P4a|calibration\endcsname{54.7}
\expandafter\def\csname cvhi@g1.TPR_calibrated|aware_tol3|payload20|P4a|calibration\endcsname{67.4}
\expandafter\def\csname cvn@g1.TPR_calibrated|aware_tol3|payload20|P4a|calibration\endcsname{183}
\expandafter\def\csname cvd@g1.TPR_calibrated|aware_tol3|payload20|P4a|calibration\endcsname{300}
\expandafter\def\csname cv@g1.TPR_calibrated|aware_tol3|presence|C0|appraisal\endcsname{1}
\expandafter\def\csname cvlo@g1.TPR_calibrated|aware_tol3|presence|C0|appraisal\endcsname{100.0}
\expandafter\def\csname cvhi@g1.TPR_calibrated|aware_tol3|presence|C0|appraisal\endcsname{100.0}
\expandafter\def\csname cvn@g1.TPR_calibrated|aware_tol3|presence|C0|appraisal\endcsname{300}
\expandafter\def\csname cvd@g1.TPR_calibrated|aware_tol3|presence|C0|appraisal\endcsname{300}
\expandafter\def\csname cv@g1.TPR_calibrated|aware_tol3|presence|C0|calibration\endcsname{1}
\expandafter\def\csname cvlo@g1.TPR_calibrated|aware_tol3|presence|C0|calibration\endcsname{100.0}
\expandafter\def\csname cvhi@g1.TPR_calibrated|aware_tol3|presence|C0|calibration\endcsname{100.0}
\expandafter\def\csname cvn@g1.TPR_calibrated|aware_tol3|presence|C0|calibration\endcsname{300}
\expandafter\def\csname cvd@g1.TPR_calibrated|aware_tol3|presence|C0|calibration\endcsname{300}
\expandafter\def\csname cv@g1.TPR_calibrated|aware_tol3|presence|P1+A|appraisal\endcsname{0.943}
\expandafter\def\csname cvlo@g1.TPR_calibrated|aware_tol3|presence|P1+A|appraisal\endcsname{91.6}
\expandafter\def\csname cvhi@g1.TPR_calibrated|aware_tol3|presence|P1+A|appraisal\endcsname{97.0}
\expandafter\def\csname cvn@g1.TPR_calibrated|aware_tol3|presence|P1+A|appraisal\endcsname{283}
\expandafter\def\csname cvd@g1.TPR_calibrated|aware_tol3|presence|P1+A|appraisal\endcsname{300}
\expandafter\def\csname cv@g1.TPR_calibrated|aware_tol3|presence|P1+A|calibration\endcsname{0.943}
\expandafter\def\csname cvlo@g1.TPR_calibrated|aware_tol3|presence|P1+A|calibration\endcsname{91.2}
\expandafter\def\csname cvhi@g1.TPR_calibrated|aware_tol3|presence|P1+A|calibration\endcsname{97.0}
\expandafter\def\csname cvn@g1.TPR_calibrated|aware_tol3|presence|P1+A|calibration\endcsname{283}
\expandafter\def\csname cvd@g1.TPR_calibrated|aware_tol3|presence|P1+A|calibration\endcsname{300}
\expandafter\def\csname cv@g1.TPR_calibrated|aware_tol3|presence|P1|appraisal\endcsname{0.957}
\expandafter\def\csname cvlo@g1.TPR_calibrated|aware_tol3|presence|P1|appraisal\endcsname{93.3}
\expandafter\def\csname cvhi@g1.TPR_calibrated|aware_tol3|presence|P1|appraisal\endcsname{98.0}
\expandafter\def\csname cvn@g1.TPR_calibrated|aware_tol3|presence|P1|appraisal\endcsname{287}
\expandafter\def\csname cvd@g1.TPR_calibrated|aware_tol3|presence|P1|appraisal\endcsname{300}
\expandafter\def\csname cv@g1.TPR_calibrated|aware_tol3|presence|P1|calibration\endcsname{0.953}
\expandafter\def\csname cvlo@g1.TPR_calibrated|aware_tol3|presence|P1|calibration\endcsname{92.9}
\expandafter\def\csname cvhi@g1.TPR_calibrated|aware_tol3|presence|P1|calibration\endcsname{97.7}
\expandafter\def\csname cvn@g1.TPR_calibrated|aware_tol3|presence|P1|calibration\endcsname{286}
\expandafter\def\csname cvd@g1.TPR_calibrated|aware_tol3|presence|P1|calibration\endcsname{300}
\expandafter\def\csname cv@g1.TPR_calibrated|aware_tol3|presence|P2+A|appraisal\endcsname{0.84}
\expandafter\def\csname cvlo@g1.TPR_calibrated|aware_tol3|presence|P2+A|appraisal\endcsname{79.3}
\expandafter\def\csname cvhi@g1.TPR_calibrated|aware_tol3|presence|P2+A|appraisal\endcsname{88.4}
\expandafter\def\csname cvn@g1.TPR_calibrated|aware_tol3|presence|P2+A|appraisal\endcsname{252}
\expandafter\def\csname cvd@g1.TPR_calibrated|aware_tol3|presence|P2+A|appraisal\endcsname{300}
\expandafter\def\csname cv@g1.TPR_calibrated|aware_tol3|presence|P2+A|calibration\endcsname{0.867}
\expandafter\def\csname cvlo@g1.TPR_calibrated|aware_tol3|presence|P2+A|calibration\endcsname{82.2}
\expandafter\def\csname cvhi@g1.TPR_calibrated|aware_tol3|presence|P2+A|calibration\endcsname{90.4}
\expandafter\def\csname cvn@g1.TPR_calibrated|aware_tol3|presence|P2+A|calibration\endcsname{260}
\expandafter\def\csname cvd@g1.TPR_calibrated|aware_tol3|presence|P2+A|calibration\endcsname{300}
\expandafter\def\csname cv@g1.TPR_calibrated|aware_tol3|presence|P2|appraisal\endcsname{0.907}
\expandafter\def\csname cvlo@g1.TPR_calibrated|aware_tol3|presence|P2|appraisal\endcsname{87.0}
\expandafter\def\csname cvhi@g1.TPR_calibrated|aware_tol3|presence|P2|appraisal\endcsname{94.0}
\expandafter\def\csname cvn@g1.TPR_calibrated|aware_tol3|presence|P2|appraisal\endcsname{272}
\expandafter\def\csname cvd@g1.TPR_calibrated|aware_tol3|presence|P2|appraisal\endcsname{300}
\expandafter\def\csname cv@g1.TPR_calibrated|aware_tol3|presence|P2|calibration\endcsname{0.893}
\expandafter\def\csname cvlo@g1.TPR_calibrated|aware_tol3|presence|P2|calibration\endcsname{85.7}
\expandafter\def\csname cvhi@g1.TPR_calibrated|aware_tol3|presence|P2|calibration\endcsname{92.7}
\expandafter\def\csname cvn@g1.TPR_calibrated|aware_tol3|presence|P2|calibration\endcsname{268}
\expandafter\def\csname cvd@g1.TPR_calibrated|aware_tol3|presence|P2|calibration\endcsname{300}
\expandafter\def\csname cv@g1.TPR_calibrated|aware_tol3|presence|P3+A|appraisal\endcsname{0.88}
\expandafter\def\csname cvlo@g1.TPR_calibrated|aware_tol3|presence|P3+A|appraisal\endcsname{83.5}
\expandafter\def\csname cvhi@g1.TPR_calibrated|aware_tol3|presence|P3+A|appraisal\endcsname{92.0}
\expandafter\def\csname cvn@g1.TPR_calibrated|aware_tol3|presence|P3+A|appraisal\endcsname{264}
\expandafter\def\csname cvd@g1.TPR_calibrated|aware_tol3|presence|P3+A|appraisal\endcsname{300}
\expandafter\def\csname cv@g1.TPR_calibrated|aware_tol3|presence|P3+A|calibration\endcsname{0.857}
\expandafter\def\csname cvlo@g1.TPR_calibrated|aware_tol3|presence|P3+A|calibration\endcsname{80.9}
\expandafter\def\csname cvhi@g1.TPR_calibrated|aware_tol3|presence|P3+A|calibration\endcsname{90.0}
\expandafter\def\csname cvn@g1.TPR_calibrated|aware_tol3|presence|P3+A|calibration\endcsname{257}
\expandafter\def\csname cvd@g1.TPR_calibrated|aware_tol3|presence|P3+A|calibration\endcsname{300}
\expandafter\def\csname cv@g1.TPR_calibrated|aware_tol3|presence|P3|appraisal\endcsname{0.87}
\expandafter\def\csname cvlo@g1.TPR_calibrated|aware_tol3|presence|P3|appraisal\endcsname{83.2}
\expandafter\def\csname cvhi@g1.TPR_calibrated|aware_tol3|presence|P3|appraisal\endcsname{90.4}
\expandafter\def\csname cvn@g1.TPR_calibrated|aware_tol3|presence|P3|appraisal\endcsname{261}
\expandafter\def\csname cvd@g1.TPR_calibrated|aware_tol3|presence|P3|appraisal\endcsname{300}
\expandafter\def\csname cv@g1.TPR_calibrated|aware_tol3|presence|P3|calibration\endcsname{0.853}
\expandafter\def\csname cvlo@g1.TPR_calibrated|aware_tol3|presence|P3|calibration\endcsname{80.5}
\expandafter\def\csname cvhi@g1.TPR_calibrated|aware_tol3|presence|P3|calibration\endcsname{89.7}
\expandafter\def\csname cvn@g1.TPR_calibrated|aware_tol3|presence|P3|calibration\endcsname{256}
\expandafter\def\csname cvd@g1.TPR_calibrated|aware_tol3|presence|P3|calibration\endcsname{300}
\expandafter\def\csname cv@g1.TPR_calibrated|aware_tol3|presence|P4a+A|appraisal\endcsname{0.293}
\expandafter\def\csname cvlo@g1.TPR_calibrated|aware_tol3|presence|P4a+A|appraisal\endcsname{22.5}
\expandafter\def\csname cvhi@g1.TPR_calibrated|aware_tol3|presence|P4a+A|appraisal\endcsname{36.4}
\expandafter\def\csname cvn@g1.TPR_calibrated|aware_tol3|presence|P4a+A|appraisal\endcsname{88}
\expandafter\def\csname cvd@g1.TPR_calibrated|aware_tol3|presence|P4a+A|appraisal\endcsname{300}
\expandafter\def\csname cv@g1.TPR_calibrated|aware_tol3|presence|P4a+A|calibration\endcsname{0.263}
\expandafter\def\csname cvlo@g1.TPR_calibrated|aware_tol3|presence|P4a+A|calibration\endcsname{20.7}
\expandafter\def\csname cvhi@g1.TPR_calibrated|aware_tol3|presence|P4a+A|calibration\endcsname{32.0}
\expandafter\def\csname cvn@g1.TPR_calibrated|aware_tol3|presence|P4a+A|calibration\endcsname{79}
\expandafter\def\csname cvd@g1.TPR_calibrated|aware_tol3|presence|P4a+A|calibration\endcsname{300}
\expandafter\def\csname cv@g1.TPR_calibrated|aware_tol3|presence|P4a|appraisal\endcsname{0.26}
\expandafter\def\csname cvlo@g1.TPR_calibrated|aware_tol3|presence|P4a|appraisal\endcsname{19.8}
\expandafter\def\csname cvhi@g1.TPR_calibrated|aware_tol3|presence|P4a|appraisal\endcsname{32.1}
\expandafter\def\csname cvn@g1.TPR_calibrated|aware_tol3|presence|P4a|appraisal\endcsname{78}
\expandafter\def\csname cvd@g1.TPR_calibrated|aware_tol3|presence|P4a|appraisal\endcsname{300}
\expandafter\def\csname cv@g1.TPR_calibrated|aware_tol3|presence|P4a|calibration\endcsname{0.237}
\expandafter\def\csname cvlo@g1.TPR_calibrated|aware_tol3|presence|P4a|calibration\endcsname{18.1}
\expandafter\def\csname cvhi@g1.TPR_calibrated|aware_tol3|presence|P4a|calibration\endcsname{29.8}
\expandafter\def\csname cvn@g1.TPR_calibrated|aware_tol3|presence|P4a|calibration\endcsname{71}
\expandafter\def\csname cvd@g1.TPR_calibrated|aware_tol3|presence|P4a|calibration\endcsname{300}
\expandafter\def\csname cv@g1.TPR_calibrated|aware_tol9|payload20|C0|appraisal\endcsname{1}
\expandafter\def\csname cvlo@g1.TPR_calibrated|aware_tol9|payload20|C0|appraisal\endcsname{100.0}
\expandafter\def\csname cvhi@g1.TPR_calibrated|aware_tol9|payload20|C0|appraisal\endcsname{100.0}
\expandafter\def\csname cvn@g1.TPR_calibrated|aware_tol9|payload20|C0|appraisal\endcsname{300}
\expandafter\def\csname cvd@g1.TPR_calibrated|aware_tol9|payload20|C0|appraisal\endcsname{300}
\expandafter\def\csname cv@g1.TPR_calibrated|aware_tol9|payload20|C0|calibration\endcsname{1}
\expandafter\def\csname cvlo@g1.TPR_calibrated|aware_tol9|payload20|C0|calibration\endcsname{100.0}
\expandafter\def\csname cvhi@g1.TPR_calibrated|aware_tol9|payload20|C0|calibration\endcsname{100.0}
\expandafter\def\csname cvn@g1.TPR_calibrated|aware_tol9|payload20|C0|calibration\endcsname{300}
\expandafter\def\csname cvd@g1.TPR_calibrated|aware_tol9|payload20|C0|calibration\endcsname{300}
\expandafter\def\csname cv@g1.TPR_calibrated|aware_tol9|payload20|P1+A|appraisal\endcsname{0.523}
\expandafter\def\csname cvlo@g1.TPR_calibrated|aware_tol9|payload20|P1+A|appraisal\endcsname{47.1}
\expandafter\def\csname cvhi@g1.TPR_calibrated|aware_tol9|payload20|P1+A|appraisal\endcsname{58.0}
\expandafter\def\csname cvn@g1.TPR_calibrated|aware_tol9|payload20|P1+A|appraisal\endcsname{157}
\expandafter\def\csname cvd@g1.TPR_calibrated|aware_tol9|payload20|P1+A|appraisal\endcsname{300}
\expandafter\def\csname cv@g1.TPR_calibrated|aware_tol9|payload20|P1+A|calibration\endcsname{0.533}
\expandafter\def\csname cvlo@g1.TPR_calibrated|aware_tol9|payload20|P1+A|calibration\endcsname{47.2}
\expandafter\def\csname cvhi@g1.TPR_calibrated|aware_tol9|payload20|P1+A|calibration\endcsname{59.3}
\expandafter\def\csname cvn@g1.TPR_calibrated|aware_tol9|payload20|P1+A|calibration\endcsname{160}
\expandafter\def\csname cvd@g1.TPR_calibrated|aware_tol9|payload20|P1+A|calibration\endcsname{300}
\expandafter\def\csname cv@g1.TPR_calibrated|aware_tol9|payload20|P1|appraisal\endcsname{0.547}
\expandafter\def\csname cvlo@g1.TPR_calibrated|aware_tol9|payload20|P1|appraisal\endcsname{48.2}
\expandafter\def\csname cvhi@g1.TPR_calibrated|aware_tol9|payload20|P1|appraisal\endcsname{60.6}
\expandafter\def\csname cvn@g1.TPR_calibrated|aware_tol9|payload20|P1|appraisal\endcsname{164}
\expandafter\def\csname cvd@g1.TPR_calibrated|aware_tol9|payload20|P1|appraisal\endcsname{300}
\expandafter\def\csname cv@g1.TPR_calibrated|aware_tol9|payload20|P1|calibration\endcsname{0.54}
\expandafter\def\csname cvlo@g1.TPR_calibrated|aware_tol9|payload20|P1|calibration\endcsname{48.1}
\expandafter\def\csname cvhi@g1.TPR_calibrated|aware_tol9|payload20|P1|calibration\endcsname{59.7}
\expandafter\def\csname cvn@g1.TPR_calibrated|aware_tol9|payload20|P1|calibration\endcsname{162}
\expandafter\def\csname cvd@g1.TPR_calibrated|aware_tol9|payload20|P1|calibration\endcsname{300}
\expandafter\def\csname cv@g1.TPR_calibrated|aware_tol9|payload20|P2+A|appraisal\endcsname{0.43}
\expandafter\def\csname cvlo@g1.TPR_calibrated|aware_tol9|payload20|P2+A|appraisal\endcsname{37.1}
\expandafter\def\csname cvhi@g1.TPR_calibrated|aware_tol9|payload20|P2+A|appraisal\endcsname{48.8}
\expandafter\def\csname cvn@g1.TPR_calibrated|aware_tol9|payload20|P2+A|appraisal\endcsname{129}
\expandafter\def\csname cvd@g1.TPR_calibrated|aware_tol9|payload20|P2+A|appraisal\endcsname{300}
\expandafter\def\csname cv@g1.TPR_calibrated|aware_tol9|payload20|P2+A|calibration\endcsname{0.443}
\expandafter\def\csname cvlo@g1.TPR_calibrated|aware_tol9|payload20|P2+A|calibration\endcsname{38.3}
\expandafter\def\csname cvhi@g1.TPR_calibrated|aware_tol9|payload20|P2+A|calibration\endcsname{50.5}
\expandafter\def\csname cvn@g1.TPR_calibrated|aware_tol9|payload20|P2+A|calibration\endcsname{133}
\expandafter\def\csname cvd@g1.TPR_calibrated|aware_tol9|payload20|P2+A|calibration\endcsname{300}
\expandafter\def\csname cv@g1.TPR_calibrated|aware_tol9|payload20|P2|appraisal\endcsname{0.5}
\expandafter\def\csname cvlo@g1.TPR_calibrated|aware_tol9|payload20|P2|appraisal\endcsname{43.5}
\expandafter\def\csname cvhi@g1.TPR_calibrated|aware_tol9|payload20|P2|appraisal\endcsname{56.7}
\expandafter\def\csname cvn@g1.TPR_calibrated|aware_tol9|payload20|P2|appraisal\endcsname{150}
\expandafter\def\csname cvd@g1.TPR_calibrated|aware_tol9|payload20|P2|appraisal\endcsname{300}
\expandafter\def\csname cv@g1.TPR_calibrated|aware_tol9|payload20|P2|calibration\endcsname{0.483}
\expandafter\def\csname cvlo@g1.TPR_calibrated|aware_tol9|payload20|P2|calibration\endcsname{42.3}
\expandafter\def\csname cvhi@g1.TPR_calibrated|aware_tol9|payload20|P2|calibration\endcsname{54.0}
\expandafter\def\csname cvn@g1.TPR_calibrated|aware_tol9|payload20|P2|calibration\endcsname{145}
\expandafter\def\csname cvd@g1.TPR_calibrated|aware_tol9|payload20|P2|calibration\endcsname{300}
\expandafter\def\csname cv@g1.TPR_calibrated|aware_tol9|payload20|P3+A|appraisal\endcsname{0.493}
\expandafter\def\csname cvlo@g1.TPR_calibrated|aware_tol9|payload20|P3+A|appraisal\endcsname{43.9}
\expandafter\def\csname cvhi@g1.TPR_calibrated|aware_tol9|payload20|P3+A|appraisal\endcsname{54.6}
\expandafter\def\csname cvn@g1.TPR_calibrated|aware_tol9|payload20|P3+A|appraisal\endcsname{148}
\expandafter\def\csname cvd@g1.TPR_calibrated|aware_tol9|payload20|P3+A|appraisal\endcsname{300}
\expandafter\def\csname cv@g1.TPR_calibrated|aware_tol9|payload20|P3+A|calibration\endcsname{0.45}
\expandafter\def\csname cvlo@g1.TPR_calibrated|aware_tol9|payload20|P3+A|calibration\endcsname{38.0}
\expandafter\def\csname cvhi@g1.TPR_calibrated|aware_tol9|payload20|P3+A|calibration\endcsname{52.0}
\expandafter\def\csname cvn@g1.TPR_calibrated|aware_tol9|payload20|P3+A|calibration\endcsname{135}
\expandafter\def\csname cvd@g1.TPR_calibrated|aware_tol9|payload20|P3+A|calibration\endcsname{300}
\expandafter\def\csname cv@g1.TPR_calibrated|aware_tol9|payload20|P3|appraisal\endcsname{0.713}
\expandafter\def\csname cvlo@g1.TPR_calibrated|aware_tol9|payload20|P3|appraisal\endcsname{66.1}
\expandafter\def\csname cvhi@g1.TPR_calibrated|aware_tol9|payload20|P3|appraisal\endcsname{76.3}
\expandafter\def\csname cvn@g1.TPR_calibrated|aware_tol9|payload20|P3|appraisal\endcsname{214}
\expandafter\def\csname cvd@g1.TPR_calibrated|aware_tol9|payload20|P3|appraisal\endcsname{300}
\expandafter\def\csname cv@g1.TPR_calibrated|aware_tol9|payload20|P3|calibration\endcsname{0.63}
\expandafter\def\csname cvlo@g1.TPR_calibrated|aware_tol9|payload20|P3|calibration\endcsname{56.8}
\expandafter\def\csname cvhi@g1.TPR_calibrated|aware_tol9|payload20|P3|calibration\endcsname{68.7}
\expandafter\def\csname cvn@g1.TPR_calibrated|aware_tol9|payload20|P3|calibration\endcsname{189}
\expandafter\def\csname cvd@g1.TPR_calibrated|aware_tol9|payload20|P3|calibration\endcsname{300}
\expandafter\def\csname cv@g1.TPR_calibrated|aware_tol9|payload20|P4a+A|appraisal\endcsname{0.193}
\expandafter\def\csname cvlo@g1.TPR_calibrated|aware_tol9|payload20|P4a+A|appraisal\endcsname{14.2}
\expandafter\def\csname cvhi@g1.TPR_calibrated|aware_tol9|payload20|P4a+A|appraisal\endcsname{24.7}
\expandafter\def\csname cvn@g1.TPR_calibrated|aware_tol9|payload20|P4a+A|appraisal\endcsname{58}
\expandafter\def\csname cvd@g1.TPR_calibrated|aware_tol9|payload20|P4a+A|appraisal\endcsname{300}
\expandafter\def\csname cv@g1.TPR_calibrated|aware_tol9|payload20|P4a+A|calibration\endcsname{0.147}
\expandafter\def\csname cvlo@g1.TPR_calibrated|aware_tol9|payload20|P4a+A|calibration\endcsname{10.3}
\expandafter\def\csname cvhi@g1.TPR_calibrated|aware_tol9|payload20|P4a+A|calibration\endcsname{19.5}
\expandafter\def\csname cvn@g1.TPR_calibrated|aware_tol9|payload20|P4a+A|calibration\endcsname{44}
\expandafter\def\csname cvd@g1.TPR_calibrated|aware_tol9|payload20|P4a+A|calibration\endcsname{300}
\expandafter\def\csname cv@g1.TPR_calibrated|aware_tol9|payload20|P4a|appraisal\endcsname{0.353}
\expandafter\def\csname cvlo@g1.TPR_calibrated|aware_tol9|payload20|P4a|appraisal\endcsname{29.7}
\expandafter\def\csname cvhi@g1.TPR_calibrated|aware_tol9|payload20|P4a|appraisal\endcsname{41.1}
\expandafter\def\csname cvn@g1.TPR_calibrated|aware_tol9|payload20|P4a|appraisal\endcsname{106}
\expandafter\def\csname cvd@g1.TPR_calibrated|aware_tol9|payload20|P4a|appraisal\endcsname{300}
\expandafter\def\csname cv@g1.TPR_calibrated|aware_tol9|payload20|P4a|calibration\endcsname{0.323}
\expandafter\def\csname cvlo@g1.TPR_calibrated|aware_tol9|payload20|P4a|calibration\endcsname{26.9}
\expandafter\def\csname cvhi@g1.TPR_calibrated|aware_tol9|payload20|P4a|calibration\endcsname{37.8}
\expandafter\def\csname cvn@g1.TPR_calibrated|aware_tol9|payload20|P4a|calibration\endcsname{97}
\expandafter\def\csname cvd@g1.TPR_calibrated|aware_tol9|payload20|P4a|calibration\endcsname{300}
\expandafter\def\csname cv@g1.TPR_calibrated|aware_tol9|presence|C0|appraisal\endcsname{1}
\expandafter\def\csname cvlo@g1.TPR_calibrated|aware_tol9|presence|C0|appraisal\endcsname{100.0}
\expandafter\def\csname cvhi@g1.TPR_calibrated|aware_tol9|presence|C0|appraisal\endcsname{100.0}
\expandafter\def\csname cvn@g1.TPR_calibrated|aware_tol9|presence|C0|appraisal\endcsname{300}
\expandafter\def\csname cvd@g1.TPR_calibrated|aware_tol9|presence|C0|appraisal\endcsname{300}
\expandafter\def\csname cv@g1.TPR_calibrated|aware_tol9|presence|C0|calibration\endcsname{1}
\expandafter\def\csname cvlo@g1.TPR_calibrated|aware_tol9|presence|C0|calibration\endcsname{100.0}
\expandafter\def\csname cvhi@g1.TPR_calibrated|aware_tol9|presence|C0|calibration\endcsname{100.0}
\expandafter\def\csname cvn@g1.TPR_calibrated|aware_tol9|presence|C0|calibration\endcsname{300}
\expandafter\def\csname cvd@g1.TPR_calibrated|aware_tol9|presence|C0|calibration\endcsname{300}
\expandafter\def\csname cv@g1.TPR_calibrated|aware_tol9|presence|P1+A|appraisal\endcsname{0.277}
\expandafter\def\csname cvlo@g1.TPR_calibrated|aware_tol9|presence|P1+A|appraisal\endcsname{22.0}
\expandafter\def\csname cvhi@g1.TPR_calibrated|aware_tol9|presence|P1+A|appraisal\endcsname{33.7}
\expandafter\def\csname cvn@g1.TPR_calibrated|aware_tol9|presence|P1+A|appraisal\endcsname{83}
\expandafter\def\csname cvd@g1.TPR_calibrated|aware_tol9|presence|P1+A|appraisal\endcsname{300}
\expandafter\def\csname cv@g1.TPR_calibrated|aware_tol9|presence|P1+A|calibration\endcsname{0.293}
\expandafter\def\csname cvlo@g1.TPR_calibrated|aware_tol9|presence|P1+A|calibration\endcsname{23.5}
\expandafter\def\csname cvhi@g1.TPR_calibrated|aware_tol9|presence|P1+A|calibration\endcsname{35.3}
\expandafter\def\csname cvn@g1.TPR_calibrated|aware_tol9|presence|P1+A|calibration\endcsname{88}
\expandafter\def\csname cvd@g1.TPR_calibrated|aware_tol9|presence|P1+A|calibration\endcsname{300}
\expandafter\def\csname cv@g1.TPR_calibrated|aware_tol9|presence|P1|appraisal\endcsname{0.363}
\expandafter\def\csname cvlo@g1.TPR_calibrated|aware_tol9|presence|P1|appraisal\endcsname{30.6}
\expandafter\def\csname cvhi@g1.TPR_calibrated|aware_tol9|presence|P1|appraisal\endcsname{42.2}
\expandafter\def\csname cvn@g1.TPR_calibrated|aware_tol9|presence|P1|appraisal\endcsname{109}
\expandafter\def\csname cvd@g1.TPR_calibrated|aware_tol9|presence|P1|appraisal\endcsname{300}
\expandafter\def\csname cv@g1.TPR_calibrated|aware_tol9|presence|P1|calibration\endcsname{0.367}
\expandafter\def\csname cvlo@g1.TPR_calibrated|aware_tol9|presence|P1|calibration\endcsname{30.6}
\expandafter\def\csname cvhi@g1.TPR_calibrated|aware_tol9|presence|P1|calibration\endcsname{42.4}
\expandafter\def\csname cvn@g1.TPR_calibrated|aware_tol9|presence|P1|calibration\endcsname{110}
\expandafter\def\csname cvd@g1.TPR_calibrated|aware_tol9|presence|P1|calibration\endcsname{300}
\expandafter\def\csname cv@g1.TPR_calibrated|aware_tol9|presence|P2+A|appraisal\endcsname{0.16}
\expandafter\def\csname cvlo@g1.TPR_calibrated|aware_tol9|presence|P2+A|appraisal\endcsname{11.3}
\expandafter\def\csname cvhi@g1.TPR_calibrated|aware_tol9|presence|P2+A|appraisal\endcsname{21.1}
\expandafter\def\csname cvn@g1.TPR_calibrated|aware_tol9|presence|P2+A|appraisal\endcsname{48}
\expandafter\def\csname cvd@g1.TPR_calibrated|aware_tol9|presence|P2+A|appraisal\endcsname{300}
\expandafter\def\csname cv@g1.TPR_calibrated|aware_tol9|presence|P2+A|calibration\endcsname{0.153}
\expandafter\def\csname cvlo@g1.TPR_calibrated|aware_tol9|presence|P2+A|calibration\endcsname{10.9}
\expandafter\def\csname cvhi@g1.TPR_calibrated|aware_tol9|presence|P2+A|calibration\endcsname{19.9}
\expandafter\def\csname cvn@g1.TPR_calibrated|aware_tol9|presence|P2+A|calibration\endcsname{46}
\expandafter\def\csname cvd@g1.TPR_calibrated|aware_tol9|presence|P2+A|calibration\endcsname{300}
\expandafter\def\csname cv@g1.TPR_calibrated|aware_tol9|presence|P2|appraisal\endcsname{0.277}
\expandafter\def\csname cvlo@g1.TPR_calibrated|aware_tol9|presence|P2|appraisal\endcsname{21.6}
\expandafter\def\csname cvhi@g1.TPR_calibrated|aware_tol9|presence|P2|appraisal\endcsname{33.7}
\expandafter\def\csname cvn@g1.TPR_calibrated|aware_tol9|presence|P2|appraisal\endcsname{83}
\expandafter\def\csname cvd@g1.TPR_calibrated|aware_tol9|presence|P2|appraisal\endcsname{300}
\expandafter\def\csname cv@g1.TPR_calibrated|aware_tol9|presence|P2|calibration\endcsname{0.263}
\expandafter\def\csname cvlo@g1.TPR_calibrated|aware_tol9|presence|P2|calibration\endcsname{20.8}
\expandafter\def\csname cvhi@g1.TPR_calibrated|aware_tol9|presence|P2|calibration\endcsname{32.0}
\expandafter\def\csname cvn@g1.TPR_calibrated|aware_tol9|presence|P2|calibration\endcsname{79}
\expandafter\def\csname cvd@g1.TPR_calibrated|aware_tol9|presence|P2|calibration\endcsname{300}
\expandafter\def\csname cv@g1.TPR_calibrated|aware_tol9|presence|P3+A|appraisal\endcsname{0.197}
\expandafter\def\csname cvlo@g1.TPR_calibrated|aware_tol9|presence|P3+A|appraisal\endcsname{14.5}
\expandafter\def\csname cvhi@g1.TPR_calibrated|aware_tol9|presence|P3+A|appraisal\endcsname{24.8}
\expandafter\def\csname cvn@g1.TPR_calibrated|aware_tol9|presence|P3+A|appraisal\endcsname{59}
\expandafter\def\csname cvd@g1.TPR_calibrated|aware_tol9|presence|P3+A|appraisal\endcsname{300}
\expandafter\def\csname cv@g1.TPR_calibrated|aware_tol9|presence|P3+A|calibration\endcsname{0.21}
\expandafter\def\csname cvlo@g1.TPR_calibrated|aware_tol9|presence|P3+A|calibration\endcsname{15.9}
\expandafter\def\csname cvhi@g1.TPR_calibrated|aware_tol9|presence|P3+A|calibration\endcsname{26.2}
\expandafter\def\csname cvn@g1.TPR_calibrated|aware_tol9|presence|P3+A|calibration\endcsname{63}
\expandafter\def\csname cvd@g1.TPR_calibrated|aware_tol9|presence|P3+A|calibration\endcsname{300}
\expandafter\def\csname cv@g1.TPR_calibrated|aware_tol9|presence|P3|appraisal\endcsname{0.247}
\expandafter\def\csname cvlo@g1.TPR_calibrated|aware_tol9|presence|P3|appraisal\endcsname{18.9}
\expandafter\def\csname cvhi@g1.TPR_calibrated|aware_tol9|presence|P3|appraisal\endcsname{30.3}
\expandafter\def\csname cvn@g1.TPR_calibrated|aware_tol9|presence|P3|appraisal\endcsname{74}
\expandafter\def\csname cvd@g1.TPR_calibrated|aware_tol9|presence|P3|appraisal\endcsname{300}
\expandafter\def\csname cv@g1.TPR_calibrated|aware_tol9|presence|P3|calibration\endcsname{0.217}
\expandafter\def\csname cvlo@g1.TPR_calibrated|aware_tol9|presence|P3|calibration\endcsname{16.5}
\expandafter\def\csname cvhi@g1.TPR_calibrated|aware_tol9|presence|P3|calibration\endcsname{26.9}
\expandafter\def\csname cvn@g1.TPR_calibrated|aware_tol9|presence|P3|calibration\endcsname{65}
\expandafter\def\csname cvd@g1.TPR_calibrated|aware_tol9|presence|P3|calibration\endcsname{300}
\expandafter\def\csname cv@g1.TPR_calibrated|aware_tol9|presence|P4a+A|appraisal\endcsname{0.0033}
\expandafter\def\csname cvlo@g1.TPR_calibrated|aware_tol9|presence|P4a+A|appraisal\endcsname{0.0}
\expandafter\def\csname cvhi@g1.TPR_calibrated|aware_tol9|presence|P4a+A|appraisal\endcsname{1.0}
\expandafter\def\csname cvn@g1.TPR_calibrated|aware_tol9|presence|P4a+A|appraisal\endcsname{1}
\expandafter\def\csname cvd@g1.TPR_calibrated|aware_tol9|presence|P4a+A|appraisal\endcsname{300}
\expandafter\def\csname cv@g1.TPR_calibrated|aware_tol9|presence|P4a+A|calibration\endcsname{0.01}
\expandafter\def\csname cvlo@g1.TPR_calibrated|aware_tol9|presence|P4a+A|calibration\endcsname{0.0}
\expandafter\def\csname cvhi@g1.TPR_calibrated|aware_tol9|presence|P4a+A|calibration\endcsname{2.3}
\expandafter\def\csname cvn@g1.TPR_calibrated|aware_tol9|presence|P4a+A|calibration\endcsname{3}
\expandafter\def\csname cvd@g1.TPR_calibrated|aware_tol9|presence|P4a+A|calibration\endcsname{300}
\expandafter\def\csname cv@g1.TPR_calibrated|aware_tol9|presence|P4a|appraisal\endcsname{0.0033}
\expandafter\def\csname cvlo@g1.TPR_calibrated|aware_tol9|presence|P4a|appraisal\endcsname{0.0}
\expandafter\def\csname cvhi@g1.TPR_calibrated|aware_tol9|presence|P4a|appraisal\endcsname{1.0}
\expandafter\def\csname cvn@g1.TPR_calibrated|aware_tol9|presence|P4a|appraisal\endcsname{1}
\expandafter\def\csname cvd@g1.TPR_calibrated|aware_tol9|presence|P4a|appraisal\endcsname{300}
\expandafter\def\csname cv@g1.TPR_calibrated|aware_tol9|presence|P4a|calibration\endcsname{0.0167}
\expandafter\def\csname cvlo@g1.TPR_calibrated|aware_tol9|presence|P4a|calibration\endcsname{0.3}
\expandafter\def\csname cvhi@g1.TPR_calibrated|aware_tol9|presence|P4a|calibration\endcsname{3.0}
\expandafter\def\csname cvn@g1.TPR_calibrated|aware_tol9|presence|P4a|calibration\endcsname{5}
\expandafter\def\csname cvd@g1.TPR_calibrated|aware_tol9|presence|P4a|calibration\endcsname{300}
\expandafter\def\csname cv@g1.TPR_calibrated|aware|payload20|C0|appraisal\endcsname{1}
\expandafter\def\csname cvlo@g1.TPR_calibrated|aware|payload20|C0|appraisal\endcsname{100.0}
\expandafter\def\csname cvhi@g1.TPR_calibrated|aware|payload20|C0|appraisal\endcsname{100.0}
\expandafter\def\csname cvn@g1.TPR_calibrated|aware|payload20|C0|appraisal\endcsname{300}
\expandafter\def\csname cvd@g1.TPR_calibrated|aware|payload20|C0|appraisal\endcsname{300}
\expandafter\def\csname cv@g1.TPR_calibrated|aware|payload20|C0|calibration\endcsname{1}
\expandafter\def\csname cvlo@g1.TPR_calibrated|aware|payload20|C0|calibration\endcsname{100.0}
\expandafter\def\csname cvhi@g1.TPR_calibrated|aware|payload20|C0|calibration\endcsname{100.0}
\expandafter\def\csname cvn@g1.TPR_calibrated|aware|payload20|C0|calibration\endcsname{300}
\expandafter\def\csname cvd@g1.TPR_calibrated|aware|payload20|C0|calibration\endcsname{300}
\expandafter\def\csname cv@g1.TPR_calibrated|aware|payload20|P1+A|appraisal\endcsname{0.81}
\expandafter\def\csname cvlo@g1.TPR_calibrated|aware|payload20|P1+A|appraisal\endcsname{76.9}
\expandafter\def\csname cvhi@g1.TPR_calibrated|aware|payload20|P1+A|appraisal\endcsname{85.1}
\expandafter\def\csname cvn@g1.TPR_calibrated|aware|payload20|P1+A|appraisal\endcsname{243}
\expandafter\def\csname cvd@g1.TPR_calibrated|aware|payload20|P1+A|appraisal\endcsname{300}
\expandafter\def\csname cv@g1.TPR_calibrated|aware|payload20|P1+A|calibration\endcsname{0.753}
\expandafter\def\csname cvlo@g1.TPR_calibrated|aware|payload20|P1+A|calibration\endcsname{70.2}
\expandafter\def\csname cvhi@g1.TPR_calibrated|aware|payload20|P1+A|calibration\endcsname{80.4}
\expandafter\def\csname cvn@g1.TPR_calibrated|aware|payload20|P1+A|calibration\endcsname{226}
\expandafter\def\csname cvd@g1.TPR_calibrated|aware|payload20|P1+A|calibration\endcsname{300}
\expandafter\def\csname cv@g1.TPR_calibrated|aware|payload20|P1|appraisal\endcsname{0.823}
\expandafter\def\csname cvlo@g1.TPR_calibrated|aware|payload20|P1|appraisal\endcsname{78.0}
\expandafter\def\csname cvhi@g1.TPR_calibrated|aware|payload20|P1|appraisal\endcsname{86.4}
\expandafter\def\csname cvn@g1.TPR_calibrated|aware|payload20|P1|appraisal\endcsname{247}
\expandafter\def\csname cvd@g1.TPR_calibrated|aware|payload20|P1|appraisal\endcsname{300}
\expandafter\def\csname cv@g1.TPR_calibrated|aware|payload20|P1|calibration\endcsname{0.81}
\expandafter\def\csname cvlo@g1.TPR_calibrated|aware|payload20|P1|calibration\endcsname{76.6}
\expandafter\def\csname cvhi@g1.TPR_calibrated|aware|payload20|P1|calibration\endcsname{85.4}
\expandafter\def\csname cvn@g1.TPR_calibrated|aware|payload20|P1|calibration\endcsname{243}
\expandafter\def\csname cvd@g1.TPR_calibrated|aware|payload20|P1|calibration\endcsname{300}
\expandafter\def\csname cv@g1.TPR_calibrated|aware|payload20|P2+A|appraisal\endcsname{0.717}
\expandafter\def\csname cvlo@g1.TPR_calibrated|aware|payload20|P2+A|appraisal\endcsname{66.3}
\expandafter\def\csname cvhi@g1.TPR_calibrated|aware|payload20|P2+A|appraisal\endcsname{77.0}
\expandafter\def\csname cvn@g1.TPR_calibrated|aware|payload20|P2+A|appraisal\endcsname{215}
\expandafter\def\csname cvd@g1.TPR_calibrated|aware|payload20|P2+A|appraisal\endcsname{300}
\expandafter\def\csname cv@g1.TPR_calibrated|aware|payload20|P2+A|calibration\endcsname{0.677}
\expandafter\def\csname cvlo@g1.TPR_calibrated|aware|payload20|P2+A|calibration\endcsname{61.9}
\expandafter\def\csname cvhi@g1.TPR_calibrated|aware|payload20|P2+A|calibration\endcsname{73.7}
\expandafter\def\csname cvn@g1.TPR_calibrated|aware|payload20|P2+A|calibration\endcsname{203}
\expandafter\def\csname cvd@g1.TPR_calibrated|aware|payload20|P2+A|calibration\endcsname{300}
\expandafter\def\csname cv@g1.TPR_calibrated|aware|payload20|P2|appraisal\endcsname{0.75}
\expandafter\def\csname cvlo@g1.TPR_calibrated|aware|payload20|P2|appraisal\endcsname{69.7}
\expandafter\def\csname cvhi@g1.TPR_calibrated|aware|payload20|P2|appraisal\endcsname{80.1}
\expandafter\def\csname cvn@g1.TPR_calibrated|aware|payload20|P2|appraisal\endcsname{225}
\expandafter\def\csname cvd@g1.TPR_calibrated|aware|payload20|P2|appraisal\endcsname{300}
\expandafter\def\csname cv@g1.TPR_calibrated|aware|payload20|P2|calibration\endcsname{0.747}
\expandafter\def\csname cvlo@g1.TPR_calibrated|aware|payload20|P2|calibration\endcsname{69.3}
\expandafter\def\csname cvhi@g1.TPR_calibrated|aware|payload20|P2|calibration\endcsname{80.0}
\expandafter\def\csname cvn@g1.TPR_calibrated|aware|payload20|P2|calibration\endcsname{224}
\expandafter\def\csname cvd@g1.TPR_calibrated|aware|payload20|P2|calibration\endcsname{300}
\expandafter\def\csname cv@g1.TPR_calibrated|aware|payload20|P3+A|appraisal\endcsname{0.727}
\expandafter\def\csname cvlo@g1.TPR_calibrated|aware|payload20|P3+A|appraisal\endcsname{66.9}
\expandafter\def\csname cvhi@g1.TPR_calibrated|aware|payload20|P3+A|appraisal\endcsname{78.3}
\expandafter\def\csname cvn@g1.TPR_calibrated|aware|payload20|P3+A|appraisal\endcsname{218}
\expandafter\def\csname cvd@g1.TPR_calibrated|aware|payload20|P3+A|appraisal\endcsname{300}
\expandafter\def\csname cv@g1.TPR_calibrated|aware|payload20|P3+A|calibration\endcsname{0.707}
\expandafter\def\csname cvlo@g1.TPR_calibrated|aware|payload20|P3+A|calibration\endcsname{65.1}
\expandafter\def\csname cvhi@g1.TPR_calibrated|aware|payload20|P3+A|calibration\endcsname{75.8}
\expandafter\def\csname cvn@g1.TPR_calibrated|aware|payload20|P3+A|calibration\endcsname{212}
\expandafter\def\csname cvd@g1.TPR_calibrated|aware|payload20|P3+A|calibration\endcsname{300}
\expandafter\def\csname cv@g1.TPR_calibrated|aware|payload20|P3|appraisal\endcsname{0.907}
\expandafter\def\csname cvlo@g1.TPR_calibrated|aware|payload20|P3|appraisal\endcsname{87.5}
\expandafter\def\csname cvhi@g1.TPR_calibrated|aware|payload20|P3|appraisal\endcsname{93.7}
\expandafter\def\csname cvn@g1.TPR_calibrated|aware|payload20|P3|appraisal\endcsname{272}
\expandafter\def\csname cvd@g1.TPR_calibrated|aware|payload20|P3|appraisal\endcsname{300}
\expandafter\def\csname cv@g1.TPR_calibrated|aware|payload20|P3|calibration\endcsname{0.863}
\expandafter\def\csname cvlo@g1.TPR_calibrated|aware|payload20|P3|calibration\endcsname{82.4}
\expandafter\def\csname cvhi@g1.TPR_calibrated|aware|payload20|P3|calibration\endcsname{90.4}
\expandafter\def\csname cvn@g1.TPR_calibrated|aware|payload20|P3|calibration\endcsname{259}
\expandafter\def\csname cvd@g1.TPR_calibrated|aware|payload20|P3|calibration\endcsname{300}
\expandafter\def\csname cv@g1.TPR_calibrated|aware|payload20|P4a+A|appraisal\endcsname{0.423}
\expandafter\def\csname cvlo@g1.TPR_calibrated|aware|payload20|P4a+A|appraisal\endcsname{36.0}
\expandafter\def\csname cvhi@g1.TPR_calibrated|aware|payload20|P4a+A|appraisal\endcsname{48.7}
\expandafter\def\csname cvn@g1.TPR_calibrated|aware|payload20|P4a+A|appraisal\endcsname{127}
\expandafter\def\csname cvd@g1.TPR_calibrated|aware|payload20|P4a+A|appraisal\endcsname{300}
\expandafter\def\csname cv@g1.TPR_calibrated|aware|payload20|P4a+A|calibration\endcsname{0.347}
\expandafter\def\csname cvlo@g1.TPR_calibrated|aware|payload20|P4a+A|calibration\endcsname{29.0}
\expandafter\def\csname cvhi@g1.TPR_calibrated|aware|payload20|P4a+A|calibration\endcsname{40.7}
\expandafter\def\csname cvn@g1.TPR_calibrated|aware|payload20|P4a+A|calibration\endcsname{104}
\expandafter\def\csname cvd@g1.TPR_calibrated|aware|payload20|P4a+A|calibration\endcsname{300}
\expandafter\def\csname cv@g1.TPR_calibrated|aware|payload20|P4a|appraisal\endcsname{0.517}
\expandafter\def\csname cvlo@g1.TPR_calibrated|aware|payload20|P4a|appraisal\endcsname{45.3}
\expandafter\def\csname cvhi@g1.TPR_calibrated|aware|payload20|P4a|appraisal\endcsname{57.7}
\expandafter\def\csname cvn@g1.TPR_calibrated|aware|payload20|P4a|appraisal\endcsname{155}
\expandafter\def\csname cvd@g1.TPR_calibrated|aware|payload20|P4a|appraisal\endcsname{300}
\expandafter\def\csname cv@g1.TPR_calibrated|aware|payload20|P4a|calibration\endcsname{0.517}
\expandafter\def\csname cvlo@g1.TPR_calibrated|aware|payload20|P4a|calibration\endcsname{45.3}
\expandafter\def\csname cvhi@g1.TPR_calibrated|aware|payload20|P4a|calibration\endcsname{57.9}
\expandafter\def\csname cvn@g1.TPR_calibrated|aware|payload20|P4a|calibration\endcsname{155}
\expandafter\def\csname cvd@g1.TPR_calibrated|aware|payload20|P4a|calibration\endcsname{300}
\expandafter\def\csname cv@g1.TPR_calibrated|aware|presence|C0|appraisal\endcsname{1}
\expandafter\def\csname cvlo@g1.TPR_calibrated|aware|presence|C0|appraisal\endcsname{100.0}
\expandafter\def\csname cvhi@g1.TPR_calibrated|aware|presence|C0|appraisal\endcsname{100.0}
\expandafter\def\csname cvn@g1.TPR_calibrated|aware|presence|C0|appraisal\endcsname{300}
\expandafter\def\csname cvd@g1.TPR_calibrated|aware|presence|C0|appraisal\endcsname{300}
\expandafter\def\csname cv@g1.TPR_calibrated|aware|presence|C0|calibration\endcsname{1}
\expandafter\def\csname cvlo@g1.TPR_calibrated|aware|presence|C0|calibration\endcsname{100.0}
\expandafter\def\csname cvhi@g1.TPR_calibrated|aware|presence|C0|calibration\endcsname{100.0}
\expandafter\def\csname cvn@g1.TPR_calibrated|aware|presence|C0|calibration\endcsname{300}
\expandafter\def\csname cvd@g1.TPR_calibrated|aware|presence|C0|calibration\endcsname{300}
\expandafter\def\csname cv@g1.TPR_calibrated|aware|presence|P1+A|appraisal\endcsname{0.74}
\expandafter\def\csname cvlo@g1.TPR_calibrated|aware|presence|P1+A|appraisal\endcsname{69.0}
\expandafter\def\csname cvhi@g1.TPR_calibrated|aware|presence|P1+A|appraisal\endcsname{79.3}
\expandafter\def\csname cvn@g1.TPR_calibrated|aware|presence|P1+A|appraisal\endcsname{222}
\expandafter\def\csname cvd@g1.TPR_calibrated|aware|presence|P1+A|appraisal\endcsname{300}
\expandafter\def\csname cv@g1.TPR_calibrated|aware|presence|P1+A|calibration\endcsname{0.763}
\expandafter\def\csname cvlo@g1.TPR_calibrated|aware|presence|P1+A|calibration\endcsname{71.5}
\expandafter\def\csname cvhi@g1.TPR_calibrated|aware|presence|P1+A|calibration\endcsname{81.0}
\expandafter\def\csname cvn@g1.TPR_calibrated|aware|presence|P1+A|calibration\endcsname{229}
\expandafter\def\csname cvd@g1.TPR_calibrated|aware|presence|P1+A|calibration\endcsname{300}
\expandafter\def\csname cv@g1.TPR_calibrated|aware|presence|P1|appraisal\endcsname{0.807}
\expandafter\def\csname cvlo@g1.TPR_calibrated|aware|presence|P1|appraisal\endcsname{76.1}
\expandafter\def\csname cvhi@g1.TPR_calibrated|aware|presence|P1|appraisal\endcsname{85.1}
\expandafter\def\csname cvn@g1.TPR_calibrated|aware|presence|P1|appraisal\endcsname{242}
\expandafter\def\csname cvd@g1.TPR_calibrated|aware|presence|P1|appraisal\endcsname{300}
\expandafter\def\csname cv@g1.TPR_calibrated|aware|presence|P1|calibration\endcsname{0.817}
\expandafter\def\csname cvlo@g1.TPR_calibrated|aware|presence|P1|calibration\endcsname{76.8}
\expandafter\def\csname cvhi@g1.TPR_calibrated|aware|presence|P1|calibration\endcsname{86.2}
\expandafter\def\csname cvn@g1.TPR_calibrated|aware|presence|P1|calibration\endcsname{245}
\expandafter\def\csname cvd@g1.TPR_calibrated|aware|presence|P1|calibration\endcsname{300}
\expandafter\def\csname cv@g1.TPR_calibrated|aware|presence|P2+A|appraisal\endcsname{0.57}
\expandafter\def\csname cvlo@g1.TPR_calibrated|aware|presence|P2+A|appraisal\endcsname{50.8}
\expandafter\def\csname cvhi@g1.TPR_calibrated|aware|presence|P2+A|appraisal\endcsname{63.1}
\expandafter\def\csname cvn@g1.TPR_calibrated|aware|presence|P2+A|appraisal\endcsname{171}
\expandafter\def\csname cvd@g1.TPR_calibrated|aware|presence|P2+A|appraisal\endcsname{300}
\expandafter\def\csname cv@g1.TPR_calibrated|aware|presence|P2+A|calibration\endcsname{0.55}
\expandafter\def\csname cvlo@g1.TPR_calibrated|aware|presence|P2+A|calibration\endcsname{48.7}
\expandafter\def\csname cvhi@g1.TPR_calibrated|aware|presence|P2+A|calibration\endcsname{60.9}
\expandafter\def\csname cvn@g1.TPR_calibrated|aware|presence|P2+A|calibration\endcsname{165}
\expandafter\def\csname cvd@g1.TPR_calibrated|aware|presence|P2+A|calibration\endcsname{300}
\expandafter\def\csname cv@g1.TPR_calibrated|aware|presence|P2|appraisal\endcsname{0.727}
\expandafter\def\csname cvlo@g1.TPR_calibrated|aware|presence|P2|appraisal\endcsname{66.6}
\expandafter\def\csname cvhi@g1.TPR_calibrated|aware|presence|P2|appraisal\endcsname{78.4}
\expandafter\def\csname cvn@g1.TPR_calibrated|aware|presence|P2|appraisal\endcsname{218}
\expandafter\def\csname cvd@g1.TPR_calibrated|aware|presence|P2|appraisal\endcsname{300}
\expandafter\def\csname cv@g1.TPR_calibrated|aware|presence|P2|calibration\endcsname{0.65}
\expandafter\def\csname cvlo@g1.TPR_calibrated|aware|presence|P2|calibration\endcsname{59.7}
\expandafter\def\csname cvhi@g1.TPR_calibrated|aware|presence|P2|calibration\endcsname{70.4}
\expandafter\def\csname cvn@g1.TPR_calibrated|aware|presence|P2|calibration\endcsname{195}
\expandafter\def\csname cvd@g1.TPR_calibrated|aware|presence|P2|calibration\endcsname{300}
\expandafter\def\csname cv@g1.TPR_calibrated|aware|presence|P3+A|appraisal\endcsname{0.647}
\expandafter\def\csname cvlo@g1.TPR_calibrated|aware|presence|P3+A|appraisal\endcsname{58.5}
\expandafter\def\csname cvhi@g1.TPR_calibrated|aware|presence|P3+A|appraisal\endcsname{70.8}
\expandafter\def\csname cvn@g1.TPR_calibrated|aware|presence|P3+A|appraisal\endcsname{194}
\expandafter\def\csname cvd@g1.TPR_calibrated|aware|presence|P3+A|appraisal\endcsname{300}
\expandafter\def\csname cv@g1.TPR_calibrated|aware|presence|P3+A|calibration\endcsname{0.633}
\expandafter\def\csname cvlo@g1.TPR_calibrated|aware|presence|P3+A|calibration\endcsname{56.4}
\expandafter\def\csname cvhi@g1.TPR_calibrated|aware|presence|P3+A|calibration\endcsname{69.8}
\expandafter\def\csname cvn@g1.TPR_calibrated|aware|presence|P3+A|calibration\endcsname{190}
\expandafter\def\csname cvd@g1.TPR_calibrated|aware|presence|P3+A|calibration\endcsname{300}
\expandafter\def\csname cv@g1.TPR_calibrated|aware|presence|P3|appraisal\endcsname{0.667}
\expandafter\def\csname cvlo@g1.TPR_calibrated|aware|presence|P3|appraisal\endcsname{60.5}
\expandafter\def\csname cvhi@g1.TPR_calibrated|aware|presence|P3|appraisal\endcsname{72.3}
\expandafter\def\csname cvn@g1.TPR_calibrated|aware|presence|P3|appraisal\endcsname{200}
\expandafter\def\csname cvd@g1.TPR_calibrated|aware|presence|P3|appraisal\endcsname{300}
\expandafter\def\csname cv@g1.TPR_calibrated|aware|presence|P3|calibration\endcsname{0.6}
\expandafter\def\csname cvlo@g1.TPR_calibrated|aware|presence|P3|calibration\endcsname{53.7}
\expandafter\def\csname cvhi@g1.TPR_calibrated|aware|presence|P3|calibration\endcsname{66.8}
\expandafter\def\csname cvn@g1.TPR_calibrated|aware|presence|P3|calibration\endcsname{180}
\expandafter\def\csname cvd@g1.TPR_calibrated|aware|presence|P3|calibration\endcsname{300}
\expandafter\def\csname cv@g1.TPR_calibrated|aware|presence|P4a+A|appraisal\endcsname{0.153}
\expandafter\def\csname cvlo@g1.TPR_calibrated|aware|presence|P4a+A|appraisal\endcsname{10.4}
\expandafter\def\csname cvhi@g1.TPR_calibrated|aware|presence|P4a+A|appraisal\endcsname{20.4}
\expandafter\def\csname cvn@g1.TPR_calibrated|aware|presence|P4a+A|appraisal\endcsname{46}
\expandafter\def\csname cvd@g1.TPR_calibrated|aware|presence|P4a+A|appraisal\endcsname{300}
\expandafter\def\csname cv@g1.TPR_calibrated|aware|presence|P4a+A|calibration\endcsname{0.09}
\expandafter\def\csname cvlo@g1.TPR_calibrated|aware|presence|P4a+A|calibration\endcsname{5.6}
\expandafter\def\csname cvhi@g1.TPR_calibrated|aware|presence|P4a+A|calibration\endcsname{13.0}
\expandafter\def\csname cvn@g1.TPR_calibrated|aware|presence|P4a+A|calibration\endcsname{27}
\expandafter\def\csname cvd@g1.TPR_calibrated|aware|presence|P4a+A|calibration\endcsname{300}
\expandafter\def\csname cv@g1.TPR_calibrated|aware|presence|P4a|appraisal\endcsname{0.113}
\expandafter\def\csname cvlo@g1.TPR_calibrated|aware|presence|P4a|appraisal\endcsname{7.1}
\expandafter\def\csname cvhi@g1.TPR_calibrated|aware|presence|P4a|appraisal\endcsname{16.1}
\expandafter\def\csname cvn@g1.TPR_calibrated|aware|presence|P4a|appraisal\endcsname{34}
\expandafter\def\csname cvd@g1.TPR_calibrated|aware|presence|P4a|appraisal\endcsname{300}
\expandafter\def\csname cv@g1.TPR_calibrated|aware|presence|P4a|calibration\endcsname{0.0867}
\expandafter\def\csname cvlo@g1.TPR_calibrated|aware|presence|P4a|calibration\endcsname{5.4}
\expandafter\def\csname cvhi@g1.TPR_calibrated|aware|presence|P4a|calibration\endcsname{12.2}
\expandafter\def\csname cvn@g1.TPR_calibrated|aware|presence|P4a|calibration\endcsname{26}
\expandafter\def\csname cvd@g1.TPR_calibrated|aware|presence|P4a|calibration\endcsname{300}
\expandafter\def\csname cv@g1.TPR_calibrated|craw_tp30|payload10|C0|appraisal\endcsname{0}
\expandafter\def\csname cvlo@g1.TPR_calibrated|craw_tp30|payload10|C0|appraisal\endcsname{0.0}
\expandafter\def\csname cvhi@g1.TPR_calibrated|craw_tp30|payload10|C0|appraisal\endcsname{0.0}
\expandafter\def\csname cvn@g1.TPR_calibrated|craw_tp30|payload10|C0|appraisal\endcsname{0}
\expandafter\def\csname cvd@g1.TPR_calibrated|craw_tp30|payload10|C0|appraisal\endcsname{300}
\expandafter\def\csname cv@g1.TPR_calibrated|craw_tp30|payload10|C0|calibration\endcsname{0}
\expandafter\def\csname cvlo@g1.TPR_calibrated|craw_tp30|payload10|C0|calibration\endcsname{0.0}
\expandafter\def\csname cvhi@g1.TPR_calibrated|craw_tp30|payload10|C0|calibration\endcsname{0.0}
\expandafter\def\csname cvn@g1.TPR_calibrated|craw_tp30|payload10|C0|calibration\endcsname{0}
\expandafter\def\csname cvd@g1.TPR_calibrated|craw_tp30|payload10|C0|calibration\endcsname{300}
\expandafter\def\csname cv@g1.TPR_calibrated|craw_tp30|payload10|P1+A|appraisal\endcsname{0}
\expandafter\def\csname cvlo@g1.TPR_calibrated|craw_tp30|payload10|P1+A|appraisal\endcsname{0.0}
\expandafter\def\csname cvhi@g1.TPR_calibrated|craw_tp30|payload10|P1+A|appraisal\endcsname{0.0}
\expandafter\def\csname cvn@g1.TPR_calibrated|craw_tp30|payload10|P1+A|appraisal\endcsname{0}
\expandafter\def\csname cvd@g1.TPR_calibrated|craw_tp30|payload10|P1+A|appraisal\endcsname{300}
\expandafter\def\csname cv@g1.TPR_calibrated|craw_tp30|payload10|P1+A|calibration\endcsname{0}
\expandafter\def\csname cvlo@g1.TPR_calibrated|craw_tp30|payload10|P1+A|calibration\endcsname{0.0}
\expandafter\def\csname cvhi@g1.TPR_calibrated|craw_tp30|payload10|P1+A|calibration\endcsname{0.0}
\expandafter\def\csname cvn@g1.TPR_calibrated|craw_tp30|payload10|P1+A|calibration\endcsname{0}
\expandafter\def\csname cvd@g1.TPR_calibrated|craw_tp30|payload10|P1+A|calibration\endcsname{300}
\expandafter\def\csname cv@g1.TPR_calibrated|craw_tp30|payload10|P1|appraisal\endcsname{0.993}
\expandafter\def\csname cvlo@g1.TPR_calibrated|craw_tp30|payload10|P1|appraisal\endcsname{98.3}
\expandafter\def\csname cvhi@g1.TPR_calibrated|craw_tp30|payload10|P1|appraisal\endcsname{100.0}
\expandafter\def\csname cvn@g1.TPR_calibrated|craw_tp30|payload10|P1|appraisal\endcsname{298}
\expandafter\def\csname cvd@g1.TPR_calibrated|craw_tp30|payload10|P1|appraisal\endcsname{300}
\expandafter\def\csname cv@g1.TPR_calibrated|craw_tp30|payload10|P1|calibration\endcsname{1}
\expandafter\def\csname cvlo@g1.TPR_calibrated|craw_tp30|payload10|P1|calibration\endcsname{100.0}
\expandafter\def\csname cvhi@g1.TPR_calibrated|craw_tp30|payload10|P1|calibration\endcsname{100.0}
\expandafter\def\csname cvn@g1.TPR_calibrated|craw_tp30|payload10|P1|calibration\endcsname{300}
\expandafter\def\csname cvd@g1.TPR_calibrated|craw_tp30|payload10|P1|calibration\endcsname{300}
\expandafter\def\csname cv@g1.TPR_calibrated|craw_tp30|payload10|P2+A|appraisal\endcsname{0.967}
\expandafter\def\csname cvlo@g1.TPR_calibrated|craw_tp30|payload10|P2+A|appraisal\endcsname{94.4}
\expandafter\def\csname cvhi@g1.TPR_calibrated|craw_tp30|payload10|P2+A|appraisal\endcsname{98.7}
\expandafter\def\csname cvn@g1.TPR_calibrated|craw_tp30|payload10|P2+A|appraisal\endcsname{290}
\expandafter\def\csname cvd@g1.TPR_calibrated|craw_tp30|payload10|P2+A|appraisal\endcsname{300}
\expandafter\def\csname cv@g1.TPR_calibrated|craw_tp30|payload10|P2+A|calibration\endcsname{0.987}
\expandafter\def\csname cvlo@g1.TPR_calibrated|craw_tp30|payload10|P2+A|calibration\endcsname{97.3}
\expandafter\def\csname cvhi@g1.TPR_calibrated|craw_tp30|payload10|P2+A|calibration\endcsname{99.7}
\expandafter\def\csname cvn@g1.TPR_calibrated|craw_tp30|payload10|P2+A|calibration\endcsname{296}
\expandafter\def\csname cvd@g1.TPR_calibrated|craw_tp30|payload10|P2+A|calibration\endcsname{300}
\expandafter\def\csname cv@g1.TPR_calibrated|craw_tp30|payload10|P2|appraisal\endcsname{0}
\expandafter\def\csname cvlo@g1.TPR_calibrated|craw_tp30|payload10|P2|appraisal\endcsname{0.0}
\expandafter\def\csname cvhi@g1.TPR_calibrated|craw_tp30|payload10|P2|appraisal\endcsname{0.0}
\expandafter\def\csname cvn@g1.TPR_calibrated|craw_tp30|payload10|P2|appraisal\endcsname{0}
\expandafter\def\csname cvd@g1.TPR_calibrated|craw_tp30|payload10|P2|appraisal\endcsname{300}
\expandafter\def\csname cv@g1.TPR_calibrated|craw_tp30|payload10|P2|calibration\endcsname{0}
\expandafter\def\csname cvlo@g1.TPR_calibrated|craw_tp30|payload10|P2|calibration\endcsname{0.0}
\expandafter\def\csname cvhi@g1.TPR_calibrated|craw_tp30|payload10|P2|calibration\endcsname{0.0}
\expandafter\def\csname cvn@g1.TPR_calibrated|craw_tp30|payload10|P2|calibration\endcsname{0}
\expandafter\def\csname cvd@g1.TPR_calibrated|craw_tp30|payload10|P2|calibration\endcsname{300}
\expandafter\def\csname cv@g1.TPR_calibrated|craw_tp30|payload10|P3+A|appraisal\endcsname{0}
\expandafter\def\csname cvlo@g1.TPR_calibrated|craw_tp30|payload10|P3+A|appraisal\endcsname{0.0}
\expandafter\def\csname cvhi@g1.TPR_calibrated|craw_tp30|payload10|P3+A|appraisal\endcsname{0.0}
\expandafter\def\csname cvn@g1.TPR_calibrated|craw_tp30|payload10|P3+A|appraisal\endcsname{0}
\expandafter\def\csname cvd@g1.TPR_calibrated|craw_tp30|payload10|P3+A|appraisal\endcsname{300}
\expandafter\def\csname cv@g1.TPR_calibrated|craw_tp30|payload10|P3+A|calibration\endcsname{0}
\expandafter\def\csname cvlo@g1.TPR_calibrated|craw_tp30|payload10|P3+A|calibration\endcsname{0.0}
\expandafter\def\csname cvhi@g1.TPR_calibrated|craw_tp30|payload10|P3+A|calibration\endcsname{0.0}
\expandafter\def\csname cvn@g1.TPR_calibrated|craw_tp30|payload10|P3+A|calibration\endcsname{0}
\expandafter\def\csname cvd@g1.TPR_calibrated|craw_tp30|payload10|P3+A|calibration\endcsname{300}
\expandafter\def\csname cv@g1.TPR_calibrated|craw_tp30|payload10|P3|appraisal\endcsname{0}
\expandafter\def\csname cvlo@g1.TPR_calibrated|craw_tp30|payload10|P3|appraisal\endcsname{0.0}
\expandafter\def\csname cvhi@g1.TPR_calibrated|craw_tp30|payload10|P3|appraisal\endcsname{0.0}
\expandafter\def\csname cvn@g1.TPR_calibrated|craw_tp30|payload10|P3|appraisal\endcsname{0}
\expandafter\def\csname cvd@g1.TPR_calibrated|craw_tp30|payload10|P3|appraisal\endcsname{300}
\expandafter\def\csname cv@g1.TPR_calibrated|craw_tp30|payload10|P3|calibration\endcsname{0}
\expandafter\def\csname cvlo@g1.TPR_calibrated|craw_tp30|payload10|P3|calibration\endcsname{0.0}
\expandafter\def\csname cvhi@g1.TPR_calibrated|craw_tp30|payload10|P3|calibration\endcsname{0.0}
\expandafter\def\csname cvn@g1.TPR_calibrated|craw_tp30|payload10|P3|calibration\endcsname{0}
\expandafter\def\csname cvd@g1.TPR_calibrated|craw_tp30|payload10|P3|calibration\endcsname{300}
\expandafter\def\csname cv@g1.TPR_calibrated|craw_tp30|payload10|P4a+A|appraisal\endcsname{0.813}
\expandafter\def\csname cvlo@g1.TPR_calibrated|craw_tp30|payload10|P4a+A|appraisal\endcsname{76.0}
\expandafter\def\csname cvhi@g1.TPR_calibrated|craw_tp30|payload10|P4a+A|appraisal\endcsname{86.4}
\expandafter\def\csname cvn@g1.TPR_calibrated|craw_tp30|payload10|P4a+A|appraisal\endcsname{244}
\expandafter\def\csname cvd@g1.TPR_calibrated|craw_tp30|payload10|P4a+A|appraisal\endcsname{300}
\expandafter\def\csname cv@g1.TPR_calibrated|craw_tp30|payload10|P4a+A|calibration\endcsname{0.867}
\expandafter\def\csname cvlo@g1.TPR_calibrated|craw_tp30|payload10|P4a+A|calibration\endcsname{82.2}
\expandafter\def\csname cvhi@g1.TPR_calibrated|craw_tp30|payload10|P4a+A|calibration\endcsname{90.9}
\expandafter\def\csname cvn@g1.TPR_calibrated|craw_tp30|payload10|P4a+A|calibration\endcsname{260}
\expandafter\def\csname cvd@g1.TPR_calibrated|craw_tp30|payload10|P4a+A|calibration\endcsname{300}
\expandafter\def\csname cv@g1.TPR_calibrated|craw_tp30|payload10|P4a|appraisal\endcsname{0.84}
\expandafter\def\csname cvlo@g1.TPR_calibrated|craw_tp30|payload10|P4a|appraisal\endcsname{78.7}
\expandafter\def\csname cvhi@g1.TPR_calibrated|craw_tp30|payload10|P4a|appraisal\endcsname{88.9}
\expandafter\def\csname cvn@g1.TPR_calibrated|craw_tp30|payload10|P4a|appraisal\endcsname{252}
\expandafter\def\csname cvd@g1.TPR_calibrated|craw_tp30|payload10|P4a|appraisal\endcsname{300}
\expandafter\def\csname cv@g1.TPR_calibrated|craw_tp30|payload10|P4a|calibration\endcsname{0.913}
\expandafter\def\csname cvlo@g1.TPR_calibrated|craw_tp30|payload10|P4a|calibration\endcsname{87.6}
\expandafter\def\csname cvhi@g1.TPR_calibrated|craw_tp30|payload10|P4a|calibration\endcsname{94.7}
\expandafter\def\csname cvn@g1.TPR_calibrated|craw_tp30|payload10|P4a|calibration\endcsname{274}
\expandafter\def\csname cvd@g1.TPR_calibrated|craw_tp30|payload10|P4a|calibration\endcsname{300}
\expandafter\def\csname cv@g1.TPR_calibrated|craw_tp50|payload10|C0|appraisal\endcsname{0}
\expandafter\def\csname cvlo@g1.TPR_calibrated|craw_tp50|payload10|C0|appraisal\endcsname{0.0}
\expandafter\def\csname cvhi@g1.TPR_calibrated|craw_tp50|payload10|C0|appraisal\endcsname{0.0}
\expandafter\def\csname cvn@g1.TPR_calibrated|craw_tp50|payload10|C0|appraisal\endcsname{0}
\expandafter\def\csname cvd@g1.TPR_calibrated|craw_tp50|payload10|C0|appraisal\endcsname{300}
\expandafter\def\csname cv@g1.TPR_calibrated|craw_tp50|payload10|C0|calibration\endcsname{0}
\expandafter\def\csname cvlo@g1.TPR_calibrated|craw_tp50|payload10|C0|calibration\endcsname{0.0}
\expandafter\def\csname cvhi@g1.TPR_calibrated|craw_tp50|payload10|C0|calibration\endcsname{0.0}
\expandafter\def\csname cvn@g1.TPR_calibrated|craw_tp50|payload10|C0|calibration\endcsname{0}
\expandafter\def\csname cvd@g1.TPR_calibrated|craw_tp50|payload10|C0|calibration\endcsname{300}
\expandafter\def\csname cv@g1.TPR_calibrated|craw_tp50|payload10|P1+A|appraisal\endcsname{0}
\expandafter\def\csname cvlo@g1.TPR_calibrated|craw_tp50|payload10|P1+A|appraisal\endcsname{0.0}
\expandafter\def\csname cvhi@g1.TPR_calibrated|craw_tp50|payload10|P1+A|appraisal\endcsname{0.0}
\expandafter\def\csname cvn@g1.TPR_calibrated|craw_tp50|payload10|P1+A|appraisal\endcsname{0}
\expandafter\def\csname cvd@g1.TPR_calibrated|craw_tp50|payload10|P1+A|appraisal\endcsname{300}
\expandafter\def\csname cv@g1.TPR_calibrated|craw_tp50|payload10|P1+A|calibration\endcsname{0}
\expandafter\def\csname cvlo@g1.TPR_calibrated|craw_tp50|payload10|P1+A|calibration\endcsname{0.0}
\expandafter\def\csname cvhi@g1.TPR_calibrated|craw_tp50|payload10|P1+A|calibration\endcsname{0.0}
\expandafter\def\csname cvn@g1.TPR_calibrated|craw_tp50|payload10|P1+A|calibration\endcsname{0}
\expandafter\def\csname cvd@g1.TPR_calibrated|craw_tp50|payload10|P1+A|calibration\endcsname{300}
\expandafter\def\csname cv@g1.TPR_calibrated|craw_tp50|payload10|P1|appraisal\endcsname{0.87}
\expandafter\def\csname cvlo@g1.TPR_calibrated|craw_tp50|payload10|P1|appraisal\endcsname{82.5}
\expandafter\def\csname cvhi@g1.TPR_calibrated|craw_tp50|payload10|P1|appraisal\endcsname{91.3}
\expandafter\def\csname cvn@g1.TPR_calibrated|craw_tp50|payload10|P1|appraisal\endcsname{261}
\expandafter\def\csname cvd@g1.TPR_calibrated|craw_tp50|payload10|P1|appraisal\endcsname{300}
\expandafter\def\csname cv@g1.TPR_calibrated|craw_tp50|payload10|P1|calibration\endcsname{0.96}
\expandafter\def\csname cvlo@g1.TPR_calibrated|craw_tp50|payload10|P1|calibration\endcsname{93.6}
\expandafter\def\csname cvhi@g1.TPR_calibrated|craw_tp50|payload10|P1|calibration\endcsname{98.0}
\expandafter\def\csname cvn@g1.TPR_calibrated|craw_tp50|payload10|P1|calibration\endcsname{288}
\expandafter\def\csname cvd@g1.TPR_calibrated|craw_tp50|payload10|P1|calibration\endcsname{300}
\expandafter\def\csname cv@g1.TPR_calibrated|craw_tp50|payload10|P2+A|appraisal\endcsname{0.767}
\expandafter\def\csname cvlo@g1.TPR_calibrated|craw_tp50|payload10|P2+A|appraisal\endcsname{71.5}
\expandafter\def\csname cvhi@g1.TPR_calibrated|craw_tp50|payload10|P2+A|appraisal\endcsname{81.6}
\expandafter\def\csname cvn@g1.TPR_calibrated|craw_tp50|payload10|P2+A|appraisal\endcsname{230}
\expandafter\def\csname cvd@g1.TPR_calibrated|craw_tp50|payload10|P2+A|appraisal\endcsname{300}
\expandafter\def\csname cv@g1.TPR_calibrated|craw_tp50|payload10|P2+A|calibration\endcsname{0.86}
\expandafter\def\csname cvlo@g1.TPR_calibrated|craw_tp50|payload10|P2+A|calibration\endcsname{81.5}
\expandafter\def\csname cvhi@g1.TPR_calibrated|craw_tp50|payload10|P2+A|calibration\endcsname{90.3}
\expandafter\def\csname cvn@g1.TPR_calibrated|craw_tp50|payload10|P2+A|calibration\endcsname{258}
\expandafter\def\csname cvd@g1.TPR_calibrated|craw_tp50|payload10|P2+A|calibration\endcsname{300}
\expandafter\def\csname cv@g1.TPR_calibrated|craw_tp50|payload10|P2|appraisal\endcsname{0}
\expandafter\def\csname cvlo@g1.TPR_calibrated|craw_tp50|payload10|P2|appraisal\endcsname{0.0}
\expandafter\def\csname cvhi@g1.TPR_calibrated|craw_tp50|payload10|P2|appraisal\endcsname{0.0}
\expandafter\def\csname cvn@g1.TPR_calibrated|craw_tp50|payload10|P2|appraisal\endcsname{0}
\expandafter\def\csname cvd@g1.TPR_calibrated|craw_tp50|payload10|P2|appraisal\endcsname{300}
\expandafter\def\csname cv@g1.TPR_calibrated|craw_tp50|payload10|P2|calibration\endcsname{0}
\expandafter\def\csname cvlo@g1.TPR_calibrated|craw_tp50|payload10|P2|calibration\endcsname{0.0}
\expandafter\def\csname cvhi@g1.TPR_calibrated|craw_tp50|payload10|P2|calibration\endcsname{0.0}
\expandafter\def\csname cvn@g1.TPR_calibrated|craw_tp50|payload10|P2|calibration\endcsname{0}
\expandafter\def\csname cvd@g1.TPR_calibrated|craw_tp50|payload10|P2|calibration\endcsname{300}
\expandafter\def\csname cv@g1.TPR_calibrated|craw_tp50|payload10|P3+A|appraisal\endcsname{0}
\expandafter\def\csname cvlo@g1.TPR_calibrated|craw_tp50|payload10|P3+A|appraisal\endcsname{0.0}
\expandafter\def\csname cvhi@g1.TPR_calibrated|craw_tp50|payload10|P3+A|appraisal\endcsname{0.0}
\expandafter\def\csname cvn@g1.TPR_calibrated|craw_tp50|payload10|P3+A|appraisal\endcsname{0}
\expandafter\def\csname cvd@g1.TPR_calibrated|craw_tp50|payload10|P3+A|appraisal\endcsname{300}
\expandafter\def\csname cv@g1.TPR_calibrated|craw_tp50|payload10|P3+A|calibration\endcsname{0}
\expandafter\def\csname cvlo@g1.TPR_calibrated|craw_tp50|payload10|P3+A|calibration\endcsname{0.0}
\expandafter\def\csname cvhi@g1.TPR_calibrated|craw_tp50|payload10|P3+A|calibration\endcsname{0.0}
\expandafter\def\csname cvn@g1.TPR_calibrated|craw_tp50|payload10|P3+A|calibration\endcsname{0}
\expandafter\def\csname cvd@g1.TPR_calibrated|craw_tp50|payload10|P3+A|calibration\endcsname{300}
\expandafter\def\csname cv@g1.TPR_calibrated|craw_tp50|payload10|P3|appraisal\endcsname{0}
\expandafter\def\csname cvlo@g1.TPR_calibrated|craw_tp50|payload10|P3|appraisal\endcsname{0.0}
\expandafter\def\csname cvhi@g1.TPR_calibrated|craw_tp50|payload10|P3|appraisal\endcsname{0.0}
\expandafter\def\csname cvn@g1.TPR_calibrated|craw_tp50|payload10|P3|appraisal\endcsname{0}
\expandafter\def\csname cvd@g1.TPR_calibrated|craw_tp50|payload10|P3|appraisal\endcsname{300}
\expandafter\def\csname cv@g1.TPR_calibrated|craw_tp50|payload10|P3|calibration\endcsname{0}
\expandafter\def\csname cvlo@g1.TPR_calibrated|craw_tp50|payload10|P3|calibration\endcsname{0.0}
\expandafter\def\csname cvhi@g1.TPR_calibrated|craw_tp50|payload10|P3|calibration\endcsname{0.0}
\expandafter\def\csname cvn@g1.TPR_calibrated|craw_tp50|payload10|P3|calibration\endcsname{0}
\expandafter\def\csname cvd@g1.TPR_calibrated|craw_tp50|payload10|P3|calibration\endcsname{300}
\expandafter\def\csname cv@g1.TPR_calibrated|craw_tp50|payload10|P4a+A|appraisal\endcsname{0.433}
\expandafter\def\csname cvlo@g1.TPR_calibrated|craw_tp50|payload10|P4a+A|appraisal\endcsname{37.0}
\expandafter\def\csname cvhi@g1.TPR_calibrated|craw_tp50|payload10|P4a+A|appraisal\endcsname{49.8}
\expandafter\def\csname cvn@g1.TPR_calibrated|craw_tp50|payload10|P4a+A|appraisal\endcsname{130}
\expandafter\def\csname cvd@g1.TPR_calibrated|craw_tp50|payload10|P4a+A|appraisal\endcsname{300}
\expandafter\def\csname cv@g1.TPR_calibrated|craw_tp50|payload10|P4a+A|calibration\endcsname{0.56}
\expandafter\def\csname cvlo@g1.TPR_calibrated|craw_tp50|payload10|P4a+A|calibration\endcsname{49.5}
\expandafter\def\csname cvhi@g1.TPR_calibrated|craw_tp50|payload10|P4a+A|calibration\endcsname{62.7}
\expandafter\def\csname cvn@g1.TPR_calibrated|craw_tp50|payload10|P4a+A|calibration\endcsname{168}
\expandafter\def\csname cvd@g1.TPR_calibrated|craw_tp50|payload10|P4a+A|calibration\endcsname{300}
\expandafter\def\csname cv@g1.TPR_calibrated|craw_tp50|payload10|P4a|appraisal\endcsname{0.527}
\expandafter\def\csname cvlo@g1.TPR_calibrated|craw_tp50|payload10|P4a|appraisal\endcsname{45.8}
\expandafter\def\csname cvhi@g1.TPR_calibrated|craw_tp50|payload10|P4a|appraisal\endcsname{59.5}
\expandafter\def\csname cvn@g1.TPR_calibrated|craw_tp50|payload10|P4a|appraisal\endcsname{158}
\expandafter\def\csname cvd@g1.TPR_calibrated|craw_tp50|payload10|P4a|appraisal\endcsname{300}
\expandafter\def\csname cv@g1.TPR_calibrated|craw_tp50|payload10|P4a|calibration\endcsname{0.61}
\expandafter\def\csname cvlo@g1.TPR_calibrated|craw_tp50|payload10|P4a|calibration\endcsname{54.5}
\expandafter\def\csname cvhi@g1.TPR_calibrated|craw_tp50|payload10|P4a|calibration\endcsname{67.3}
\expandafter\def\csname cvn@g1.TPR_calibrated|craw_tp50|payload10|P4a|calibration\endcsname{183}
\expandafter\def\csname cvd@g1.TPR_calibrated|craw_tp50|payload10|P4a|calibration\endcsname{300}
\expandafter\def\csname cv@g1.TPR_calibrated|craw|payload10|C0|appraisal\endcsname{0}
\expandafter\def\csname cvlo@g1.TPR_calibrated|craw|payload10|C0|appraisal\endcsname{0.0}
\expandafter\def\csname cvhi@g1.TPR_calibrated|craw|payload10|C0|appraisal\endcsname{0.0}
\expandafter\def\csname cvn@g1.TPR_calibrated|craw|payload10|C0|appraisal\endcsname{0}
\expandafter\def\csname cvd@g1.TPR_calibrated|craw|payload10|C0|appraisal\endcsname{300}
\expandafter\def\csname cv@g1.TPR_calibrated|craw|payload10|C0|calibration\endcsname{0}
\expandafter\def\csname cvlo@g1.TPR_calibrated|craw|payload10|C0|calibration\endcsname{0.0}
\expandafter\def\csname cvhi@g1.TPR_calibrated|craw|payload10|C0|calibration\endcsname{0.0}
\expandafter\def\csname cvn@g1.TPR_calibrated|craw|payload10|C0|calibration\endcsname{0}
\expandafter\def\csname cvd@g1.TPR_calibrated|craw|payload10|C0|calibration\endcsname{300}
\expandafter\def\csname cv@g1.TPR_calibrated|craw|payload10|P1+A|appraisal\endcsname{0}
\expandafter\def\csname cvlo@g1.TPR_calibrated|craw|payload10|P1+A|appraisal\endcsname{0.0}
\expandafter\def\csname cvhi@g1.TPR_calibrated|craw|payload10|P1+A|appraisal\endcsname{0.0}
\expandafter\def\csname cvn@g1.TPR_calibrated|craw|payload10|P1+A|appraisal\endcsname{0}
\expandafter\def\csname cvd@g1.TPR_calibrated|craw|payload10|P1+A|appraisal\endcsname{300}
\expandafter\def\csname cv@g1.TPR_calibrated|craw|payload10|P1+A|calibration\endcsname{0}
\expandafter\def\csname cvlo@g1.TPR_calibrated|craw|payload10|P1+A|calibration\endcsname{0.0}
\expandafter\def\csname cvhi@g1.TPR_calibrated|craw|payload10|P1+A|calibration\endcsname{0.0}
\expandafter\def\csname cvn@g1.TPR_calibrated|craw|payload10|P1+A|calibration\endcsname{0}
\expandafter\def\csname cvd@g1.TPR_calibrated|craw|payload10|P1+A|calibration\endcsname{300}
\expandafter\def\csname cv@g1.TPR_calibrated|craw|payload10|P1|appraisal\endcsname{1}
\expandafter\def\csname cvlo@g1.TPR_calibrated|craw|payload10|P1|appraisal\endcsname{100.0}
\expandafter\def\csname cvhi@g1.TPR_calibrated|craw|payload10|P1|appraisal\endcsname{100.0}
\expandafter\def\csname cvn@g1.TPR_calibrated|craw|payload10|P1|appraisal\endcsname{300}
\expandafter\def\csname cvd@g1.TPR_calibrated|craw|payload10|P1|appraisal\endcsname{300}
\expandafter\def\csname cv@g1.TPR_calibrated|craw|payload10|P1|calibration\endcsname{1}
\expandafter\def\csname cvlo@g1.TPR_calibrated|craw|payload10|P1|calibration\endcsname{100.0}
\expandafter\def\csname cvhi@g1.TPR_calibrated|craw|payload10|P1|calibration\endcsname{100.0}
\expandafter\def\csname cvn@g1.TPR_calibrated|craw|payload10|P1|calibration\endcsname{300}
\expandafter\def\csname cvd@g1.TPR_calibrated|craw|payload10|P1|calibration\endcsname{300}
\expandafter\def\csname cv@g1.TPR_calibrated|craw|payload10|P2+A|appraisal\endcsname{1}
\expandafter\def\csname cvlo@g1.TPR_calibrated|craw|payload10|P2+A|appraisal\endcsname{100.0}
\expandafter\def\csname cvhi@g1.TPR_calibrated|craw|payload10|P2+A|appraisal\endcsname{100.0}
\expandafter\def\csname cvn@g1.TPR_calibrated|craw|payload10|P2+A|appraisal\endcsname{300}
\expandafter\def\csname cvd@g1.TPR_calibrated|craw|payload10|P2+A|appraisal\endcsname{300}
\expandafter\def\csname cv@g1.TPR_calibrated|craw|payload10|P2+A|calibration\endcsname{1}
\expandafter\def\csname cvlo@g1.TPR_calibrated|craw|payload10|P2+A|calibration\endcsname{100.0}
\expandafter\def\csname cvhi@g1.TPR_calibrated|craw|payload10|P2+A|calibration\endcsname{100.0}
\expandafter\def\csname cvn@g1.TPR_calibrated|craw|payload10|P2+A|calibration\endcsname{300}
\expandafter\def\csname cvd@g1.TPR_calibrated|craw|payload10|P2+A|calibration\endcsname{300}
\expandafter\def\csname cv@g1.TPR_calibrated|craw|payload10|P2|appraisal\endcsname{0}
\expandafter\def\csname cvlo@g1.TPR_calibrated|craw|payload10|P2|appraisal\endcsname{0.0}
\expandafter\def\csname cvhi@g1.TPR_calibrated|craw|payload10|P2|appraisal\endcsname{0.0}
\expandafter\def\csname cvn@g1.TPR_calibrated|craw|payload10|P2|appraisal\endcsname{0}
\expandafter\def\csname cvd@g1.TPR_calibrated|craw|payload10|P2|appraisal\endcsname{300}
\expandafter\def\csname cv@g1.TPR_calibrated|craw|payload10|P2|calibration\endcsname{0}
\expandafter\def\csname cvlo@g1.TPR_calibrated|craw|payload10|P2|calibration\endcsname{0.0}
\expandafter\def\csname cvhi@g1.TPR_calibrated|craw|payload10|P2|calibration\endcsname{0.0}
\expandafter\def\csname cvn@g1.TPR_calibrated|craw|payload10|P2|calibration\endcsname{0}
\expandafter\def\csname cvd@g1.TPR_calibrated|craw|payload10|P2|calibration\endcsname{300}
\expandafter\def\csname cv@g1.TPR_calibrated|craw|payload10|P3+A|appraisal\endcsname{0}
\expandafter\def\csname cvlo@g1.TPR_calibrated|craw|payload10|P3+A|appraisal\endcsname{0.0}
\expandafter\def\csname cvhi@g1.TPR_calibrated|craw|payload10|P3+A|appraisal\endcsname{0.0}
\expandafter\def\csname cvn@g1.TPR_calibrated|craw|payload10|P3+A|appraisal\endcsname{0}
\expandafter\def\csname cvd@g1.TPR_calibrated|craw|payload10|P3+A|appraisal\endcsname{300}
\expandafter\def\csname cv@g1.TPR_calibrated|craw|payload10|P3+A|calibration\endcsname{0}
\expandafter\def\csname cvlo@g1.TPR_calibrated|craw|payload10|P3+A|calibration\endcsname{0.0}
\expandafter\def\csname cvhi@g1.TPR_calibrated|craw|payload10|P3+A|calibration\endcsname{0.0}
\expandafter\def\csname cvn@g1.TPR_calibrated|craw|payload10|P3+A|calibration\endcsname{0}
\expandafter\def\csname cvd@g1.TPR_calibrated|craw|payload10|P3+A|calibration\endcsname{300}
\expandafter\def\csname cv@g1.TPR_calibrated|craw|payload10|P3|appraisal\endcsname{0}
\expandafter\def\csname cvlo@g1.TPR_calibrated|craw|payload10|P3|appraisal\endcsname{0.0}
\expandafter\def\csname cvhi@g1.TPR_calibrated|craw|payload10|P3|appraisal\endcsname{0.0}
\expandafter\def\csname cvn@g1.TPR_calibrated|craw|payload10|P3|appraisal\endcsname{0}
\expandafter\def\csname cvd@g1.TPR_calibrated|craw|payload10|P3|appraisal\endcsname{300}
\expandafter\def\csname cv@g1.TPR_calibrated|craw|payload10|P3|calibration\endcsname{0}
\expandafter\def\csname cvlo@g1.TPR_calibrated|craw|payload10|P3|calibration\endcsname{0.0}
\expandafter\def\csname cvhi@g1.TPR_calibrated|craw|payload10|P3|calibration\endcsname{0.0}
\expandafter\def\csname cvn@g1.TPR_calibrated|craw|payload10|P3|calibration\endcsname{0}
\expandafter\def\csname cvd@g1.TPR_calibrated|craw|payload10|P3|calibration\endcsname{300}
\expandafter\def\csname cv@g1.TPR_calibrated|craw|payload10|P4a+A|appraisal\endcsname{0.99}
\expandafter\def\csname cvlo@g1.TPR_calibrated|craw|payload10|P4a+A|appraisal\endcsname{97.7}
\expandafter\def\csname cvhi@g1.TPR_calibrated|craw|payload10|P4a+A|appraisal\endcsname{100.0}
\expandafter\def\csname cvn@g1.TPR_calibrated|craw|payload10|P4a+A|appraisal\endcsname{297}
\expandafter\def\csname cvd@g1.TPR_calibrated|craw|payload10|P4a+A|appraisal\endcsname{300}
\expandafter\def\csname cv@g1.TPR_calibrated|craw|payload10|P4a+A|calibration\endcsname{0.98}
\expandafter\def\csname cvlo@g1.TPR_calibrated|craw|payload10|P4a+A|calibration\endcsname{96.3}
\expandafter\def\csname cvhi@g1.TPR_calibrated|craw|payload10|P4a+A|calibration\endcsname{99.3}
\expandafter\def\csname cvn@g1.TPR_calibrated|craw|payload10|P4a+A|calibration\endcsname{294}
\expandafter\def\csname cvd@g1.TPR_calibrated|craw|payload10|P4a+A|calibration\endcsname{300}
\expandafter\def\csname cv@g1.TPR_calibrated|craw|payload10|P4a|appraisal\endcsname{0.98}
\expandafter\def\csname cvlo@g1.TPR_calibrated|craw|payload10|P4a|appraisal\endcsname{96.3}
\expandafter\def\csname cvhi@g1.TPR_calibrated|craw|payload10|P4a|appraisal\endcsname{99.3}
\expandafter\def\csname cvn@g1.TPR_calibrated|craw|payload10|P4a|appraisal\endcsname{294}
\expandafter\def\csname cvd@g1.TPR_calibrated|craw|payload10|P4a|appraisal\endcsname{300}
\expandafter\def\csname cv@g1.TPR_calibrated|craw|payload10|P4a|calibration\endcsname{0.993}
\expandafter\def\csname cvlo@g1.TPR_calibrated|craw|payload10|P4a|calibration\endcsname{98.3}
\expandafter\def\csname cvhi@g1.TPR_calibrated|craw|payload10|P4a|calibration\endcsname{100.0}
\expandafter\def\csname cvn@g1.TPR_calibrated|craw|payload10|P4a|calibration\endcsname{298}
\expandafter\def\csname cvd@g1.TPR_calibrated|craw|payload10|P4a|calibration\endcsname{300}
\expandafter\def\csname cv@g1.TPR_calibrated|perth|presence|C0|appraisal\endcsname{0.99}
\expandafter\def\csname cvlo@g1.TPR_calibrated|perth|presence|C0|appraisal\endcsname{97.3}
\expandafter\def\csname cvhi@g1.TPR_calibrated|perth|presence|C0|appraisal\endcsname{100.0}
\expandafter\def\csname cvn@g1.TPR_calibrated|perth|presence|C0|appraisal\endcsname{297}
\expandafter\def\csname cvd@g1.TPR_calibrated|perth|presence|C0|appraisal\endcsname{300}
\expandafter\def\csname cv@g1.TPR_calibrated|perth|presence|C0|calibration\endcsname{0.993}
\expandafter\def\csname cvlo@g1.TPR_calibrated|perth|presence|C0|calibration\endcsname{98.3}
\expandafter\def\csname cvhi@g1.TPR_calibrated|perth|presence|C0|calibration\endcsname{100.0}
\expandafter\def\csname cvn@g1.TPR_calibrated|perth|presence|C0|calibration\endcsname{298}
\expandafter\def\csname cvd@g1.TPR_calibrated|perth|presence|C0|calibration\endcsname{300}
\expandafter\def\csname cv@g1.TPR_calibrated|perth|presence|P1+A|appraisal\endcsname{0.833}
\expandafter\def\csname cvlo@g1.TPR_calibrated|perth|presence|P1+A|appraisal\endcsname{77.5}
\expandafter\def\csname cvhi@g1.TPR_calibrated|perth|presence|P1+A|appraisal\endcsname{88.7}
\expandafter\def\csname cvn@g1.TPR_calibrated|perth|presence|P1+A|appraisal\endcsname{250}
\expandafter\def\csname cvd@g1.TPR_calibrated|perth|presence|P1+A|appraisal\endcsname{300}
\expandafter\def\csname cv@g1.TPR_calibrated|perth|presence|P1+A|calibration\endcsname{0.883}
\expandafter\def\csname cvlo@g1.TPR_calibrated|perth|presence|P1+A|calibration\endcsname{82.8}
\expandafter\def\csname cvhi@g1.TPR_calibrated|perth|presence|P1+A|calibration\endcsname{93.3}
\expandafter\def\csname cvn@g1.TPR_calibrated|perth|presence|P1+A|calibration\endcsname{265}
\expandafter\def\csname cvd@g1.TPR_calibrated|perth|presence|P1+A|calibration\endcsname{300}
\expandafter\def\csname cv@g1.TPR_calibrated|perth|presence|P1|appraisal\endcsname{0.843}
\expandafter\def\csname cvlo@g1.TPR_calibrated|perth|presence|P1|appraisal\endcsname{79.1}
\expandafter\def\csname cvhi@g1.TPR_calibrated|perth|presence|P1|appraisal\endcsname{89.7}
\expandafter\def\csname cvn@g1.TPR_calibrated|perth|presence|P1|appraisal\endcsname{253}
\expandafter\def\csname cvd@g1.TPR_calibrated|perth|presence|P1|appraisal\endcsname{300}
\expandafter\def\csname cv@g1.TPR_calibrated|perth|presence|P1|calibration\endcsname{0.863}
\expandafter\def\csname cvlo@g1.TPR_calibrated|perth|presence|P1|calibration\endcsname{80.7}
\expandafter\def\csname cvhi@g1.TPR_calibrated|perth|presence|P1|calibration\endcsname{91.5}
\expandafter\def\csname cvn@g1.TPR_calibrated|perth|presence|P1|calibration\endcsname{259}
\expandafter\def\csname cvd@g1.TPR_calibrated|perth|presence|P1|calibration\endcsname{300}
\expandafter\def\csname cv@g1.TPR_calibrated|perth|presence|P2+A|appraisal\endcsname{0.777}
\expandafter\def\csname cvlo@g1.TPR_calibrated|perth|presence|P2+A|appraisal\endcsname{70.3}
\expandafter\def\csname cvhi@g1.TPR_calibrated|perth|presence|P2+A|appraisal\endcsname{84.3}
\expandafter\def\csname cvn@g1.TPR_calibrated|perth|presence|P2+A|appraisal\endcsname{233}
\expandafter\def\csname cvd@g1.TPR_calibrated|perth|presence|P2+A|appraisal\endcsname{300}
\expandafter\def\csname cv@g1.TPR_calibrated|perth|presence|P2+A|calibration\endcsname{0.823}
\expandafter\def\csname cvlo@g1.TPR_calibrated|perth|presence|P2+A|calibration\endcsname{77.1}
\expandafter\def\csname cvhi@g1.TPR_calibrated|perth|presence|P2+A|calibration\endcsname{87.3}
\expandafter\def\csname cvn@g1.TPR_calibrated|perth|presence|P2+A|calibration\endcsname{247}
\expandafter\def\csname cvd@g1.TPR_calibrated|perth|presence|P2+A|calibration\endcsname{300}
\expandafter\def\csname cv@g1.TPR_calibrated|perth|presence|P2|appraisal\endcsname{0.9}
\expandafter\def\csname cvlo@g1.TPR_calibrated|perth|presence|P2|appraisal\endcsname{86.2}
\expandafter\def\csname cvhi@g1.TPR_calibrated|perth|presence|P2|appraisal\endcsname{93.4}
\expandafter\def\csname cvn@g1.TPR_calibrated|perth|presence|P2|appraisal\endcsname{270}
\expandafter\def\csname cvd@g1.TPR_calibrated|perth|presence|P2|appraisal\endcsname{300}
\expandafter\def\csname cv@g1.TPR_calibrated|perth|presence|P2|calibration\endcsname{0.88}
\expandafter\def\csname cvlo@g1.TPR_calibrated|perth|presence|P2|calibration\endcsname{83.2}
\expandafter\def\csname cvhi@g1.TPR_calibrated|perth|presence|P2|calibration\endcsname{92.4}
\expandafter\def\csname cvn@g1.TPR_calibrated|perth|presence|P2|calibration\endcsname{264}
\expandafter\def\csname cvd@g1.TPR_calibrated|perth|presence|P2|calibration\endcsname{300}
\expandafter\def\csname cv@g1.TPR_calibrated|perth|presence|P3+A|appraisal\endcsname{0.543}
\expandafter\def\csname cvlo@g1.TPR_calibrated|perth|presence|P3+A|appraisal\endcsname{46.0}
\expandafter\def\csname cvhi@g1.TPR_calibrated|perth|presence|P3+A|appraisal\endcsname{62.9}
\expandafter\def\csname cvn@g1.TPR_calibrated|perth|presence|P3+A|appraisal\endcsname{163}
\expandafter\def\csname cvd@g1.TPR_calibrated|perth|presence|P3+A|appraisal\endcsname{300}
\expandafter\def\csname cv@g1.TPR_calibrated|perth|presence|P3+A|calibration\endcsname{0.607}
\expandafter\def\csname cvlo@g1.TPR_calibrated|perth|presence|P3+A|calibration\endcsname{53.2}
\expandafter\def\csname cvhi@g1.TPR_calibrated|perth|presence|P3+A|calibration\endcsname{67.9}
\expandafter\def\csname cvn@g1.TPR_calibrated|perth|presence|P3+A|calibration\endcsname{182}
\expandafter\def\csname cvd@g1.TPR_calibrated|perth|presence|P3+A|calibration\endcsname{300}
\expandafter\def\csname cv@g1.TPR_calibrated|perth|presence|P3|appraisal\endcsname{0.75}
\expandafter\def\csname cvlo@g1.TPR_calibrated|perth|presence|P3|appraisal\endcsname{67.9}
\expandafter\def\csname cvhi@g1.TPR_calibrated|perth|presence|P3|appraisal\endcsname{81.8}
\expandafter\def\csname cvn@g1.TPR_calibrated|perth|presence|P3|appraisal\endcsname{225}
\expandafter\def\csname cvd@g1.TPR_calibrated|perth|presence|P3|appraisal\endcsname{300}
\expandafter\def\csname cv@g1.TPR_calibrated|perth|presence|P3|calibration\endcsname{0.793}
\expandafter\def\csname cvlo@g1.TPR_calibrated|perth|presence|P3|calibration\endcsname{72.5}
\expandafter\def\csname cvhi@g1.TPR_calibrated|perth|presence|P3|calibration\endcsname{85.9}
\expandafter\def\csname cvn@g1.TPR_calibrated|perth|presence|P3|calibration\endcsname{238}
\expandafter\def\csname cvd@g1.TPR_calibrated|perth|presence|P3|calibration\endcsname{300}
\expandafter\def\csname cv@g1.TPR_calibrated|perth|presence|P4a+A|appraisal\endcsname{0.207}
\expandafter\def\csname cvlo@g1.TPR_calibrated|perth|presence|P4a+A|appraisal\endcsname{13.7}
\expandafter\def\csname cvhi@g1.TPR_calibrated|perth|presence|P4a+A|appraisal\endcsname{27.4}
\expandafter\def\csname cvn@g1.TPR_calibrated|perth|presence|P4a+A|appraisal\endcsname{62}
\expandafter\def\csname cvd@g1.TPR_calibrated|perth|presence|P4a+A|appraisal\endcsname{300}
\expandafter\def\csname cv@g1.TPR_calibrated|perth|presence|P4a+A|calibration\endcsname{0.233}
\expandafter\def\csname cvlo@g1.TPR_calibrated|perth|presence|P4a+A|calibration\endcsname{16.7}
\expandafter\def\csname cvhi@g1.TPR_calibrated|perth|presence|P4a+A|calibration\endcsname{30.3}
\expandafter\def\csname cvn@g1.TPR_calibrated|perth|presence|P4a+A|calibration\endcsname{70}
\expandafter\def\csname cvd@g1.TPR_calibrated|perth|presence|P4a+A|calibration\endcsname{300}
\expandafter\def\csname cv@g1.TPR_calibrated|perth|presence|P4a|appraisal\endcsname{0.413}
\expandafter\def\csname cvlo@g1.TPR_calibrated|perth|presence|P4a|appraisal\endcsname{32.1}
\expandafter\def\csname cvhi@g1.TPR_calibrated|perth|presence|P4a|appraisal\endcsname{50.3}
\expandafter\def\csname cvn@g1.TPR_calibrated|perth|presence|P4a|appraisal\endcsname{124}
\expandafter\def\csname cvd@g1.TPR_calibrated|perth|presence|P4a|appraisal\endcsname{300}
\expandafter\def\csname cv@g1.TPR_calibrated|perth|presence|P4a|calibration\endcsname{0.447}
\expandafter\def\csname cvlo@g1.TPR_calibrated|perth|presence|P4a|calibration\endcsname{36.4}
\expandafter\def\csname cvhi@g1.TPR_calibrated|perth|presence|P4a|calibration\endcsname{53.0}
\expandafter\def\csname cvn@g1.TPR_calibrated|perth|presence|P4a|calibration\endcsname{134}
\expandafter\def\csname cvd@g1.TPR_calibrated|perth|presence|P4a|calibration\endcsname{300}
\expandafter\def\csname cv@g1.TPR_calibrated|timbre|payload10|C0|appraisal\endcsname{1}
\expandafter\def\csname cvlo@g1.TPR_calibrated|timbre|payload10|C0|appraisal\endcsname{100.0}
\expandafter\def\csname cvhi@g1.TPR_calibrated|timbre|payload10|C0|appraisal\endcsname{100.0}
\expandafter\def\csname cvn@g1.TPR_calibrated|timbre|payload10|C0|appraisal\endcsname{300}
\expandafter\def\csname cvd@g1.TPR_calibrated|timbre|payload10|C0|appraisal\endcsname{300}
\expandafter\def\csname cv@g1.TPR_calibrated|timbre|payload10|C0|calibration\endcsname{1}
\expandafter\def\csname cvlo@g1.TPR_calibrated|timbre|payload10|C0|calibration\endcsname{100.0}
\expandafter\def\csname cvhi@g1.TPR_calibrated|timbre|payload10|C0|calibration\endcsname{100.0}
\expandafter\def\csname cvn@g1.TPR_calibrated|timbre|payload10|C0|calibration\endcsname{300}
\expandafter\def\csname cvd@g1.TPR_calibrated|timbre|payload10|C0|calibration\endcsname{300}
\expandafter\def\csname cv@g1.TPR_calibrated|timbre|payload10|P1+A|appraisal\endcsname{0.947}
\expandafter\def\csname cvlo@g1.TPR_calibrated|timbre|payload10|P1+A|appraisal\endcsname{92.0}
\expandafter\def\csname cvhi@g1.TPR_calibrated|timbre|payload10|P1+A|appraisal\endcsname{97.0}
\expandafter\def\csname cvn@g1.TPR_calibrated|timbre|payload10|P1+A|appraisal\endcsname{284}
\expandafter\def\csname cvd@g1.TPR_calibrated|timbre|payload10|P1+A|appraisal\endcsname{300}
\expandafter\def\csname cv@g1.TPR_calibrated|timbre|payload10|P1+A|calibration\endcsname{0.963}
\expandafter\def\csname cvlo@g1.TPR_calibrated|timbre|payload10|P1+A|calibration\endcsname{94.3}
\expandafter\def\csname cvhi@g1.TPR_calibrated|timbre|payload10|P1+A|calibration\endcsname{98.3}
\expandafter\def\csname cvn@g1.TPR_calibrated|timbre|payload10|P1+A|calibration\endcsname{289}
\expandafter\def\csname cvd@g1.TPR_calibrated|timbre|payload10|P1+A|calibration\endcsname{300}
\expandafter\def\csname cv@g1.TPR_calibrated|timbre|payload10|P1|appraisal\endcsname{0.983}
\expandafter\def\csname cvlo@g1.TPR_calibrated|timbre|payload10|P1|appraisal\endcsname{97.0}
\expandafter\def\csname cvhi@g1.TPR_calibrated|timbre|payload10|P1|appraisal\endcsname{99.7}
\expandafter\def\csname cvn@g1.TPR_calibrated|timbre|payload10|P1|appraisal\endcsname{295}
\expandafter\def\csname cvd@g1.TPR_calibrated|timbre|payload10|P1|appraisal\endcsname{300}
\expandafter\def\csname cv@g1.TPR_calibrated|timbre|payload10|P1|calibration\endcsname{0.983}
\expandafter\def\csname cvlo@g1.TPR_calibrated|timbre|payload10|P1|calibration\endcsname{96.4}
\expandafter\def\csname cvhi@g1.TPR_calibrated|timbre|payload10|P1|calibration\endcsname{99.7}
\expandafter\def\csname cvn@g1.TPR_calibrated|timbre|payload10|P1|calibration\endcsname{295}
\expandafter\def\csname cvd@g1.TPR_calibrated|timbre|payload10|P1|calibration\endcsname{300}
\expandafter\def\csname cv@g1.TPR_calibrated|timbre|payload10|P2+A|appraisal\endcsname{0.827}
\expandafter\def\csname cvlo@g1.TPR_calibrated|timbre|payload10|P2+A|appraisal\endcsname{78.2}
\expandafter\def\csname cvhi@g1.TPR_calibrated|timbre|payload10|P2+A|appraisal\endcsname{87.0}
\expandafter\def\csname cvn@g1.TPR_calibrated|timbre|payload10|P2+A|appraisal\endcsname{248}
\expandafter\def\csname cvd@g1.TPR_calibrated|timbre|payload10|P2+A|appraisal\endcsname{300}
\expandafter\def\csname cv@g1.TPR_calibrated|timbre|payload10|P2+A|calibration\endcsname{0.84}
\expandafter\def\csname cvlo@g1.TPR_calibrated|timbre|payload10|P2+A|calibration\endcsname{79.4}
\expandafter\def\csname cvhi@g1.TPR_calibrated|timbre|payload10|P2+A|calibration\endcsname{88.3}
\expandafter\def\csname cvn@g1.TPR_calibrated|timbre|payload10|P2+A|calibration\endcsname{252}
\expandafter\def\csname cvd@g1.TPR_calibrated|timbre|payload10|P2+A|calibration\endcsname{300}
\expandafter\def\csname cv@g1.TPR_calibrated|timbre|payload10|P2|appraisal\endcsname{0}
\expandafter\def\csname cvlo@g1.TPR_calibrated|timbre|payload10|P2|appraisal\endcsname{0.0}
\expandafter\def\csname cvhi@g1.TPR_calibrated|timbre|payload10|P2|appraisal\endcsname{0.0}
\expandafter\def\csname cvn@g1.TPR_calibrated|timbre|payload10|P2|appraisal\endcsname{0}
\expandafter\def\csname cvd@g1.TPR_calibrated|timbre|payload10|P2|appraisal\endcsname{300}
\expandafter\def\csname cv@g1.TPR_calibrated|timbre|payload10|P2|calibration\endcsname{0}
\expandafter\def\csname cvlo@g1.TPR_calibrated|timbre|payload10|P2|calibration\endcsname{0.0}
\expandafter\def\csname cvhi@g1.TPR_calibrated|timbre|payload10|P2|calibration\endcsname{0.0}
\expandafter\def\csname cvn@g1.TPR_calibrated|timbre|payload10|P2|calibration\endcsname{0}
\expandafter\def\csname cvd@g1.TPR_calibrated|timbre|payload10|P2|calibration\endcsname{300}
\expandafter\def\csname cv@g1.TPR_calibrated|timbre|payload10|P3+A|appraisal\endcsname{0.283}
\expandafter\def\csname cvlo@g1.TPR_calibrated|timbre|payload10|P3+A|appraisal\endcsname{22.8}
\expandafter\def\csname cvhi@g1.TPR_calibrated|timbre|payload10|P3+A|appraisal\endcsname{33.8}
\expandafter\def\csname cvn@g1.TPR_calibrated|timbre|payload10|P3+A|appraisal\endcsname{85}
\expandafter\def\csname cvd@g1.TPR_calibrated|timbre|payload10|P3+A|appraisal\endcsname{300}
\expandafter\def\csname cv@g1.TPR_calibrated|timbre|payload10|P3+A|calibration\endcsname{0.227}
\expandafter\def\csname cvlo@g1.TPR_calibrated|timbre|payload10|P3+A|calibration\endcsname{18.1}
\expandafter\def\csname cvhi@g1.TPR_calibrated|timbre|payload10|P3+A|calibration\endcsname{27.1}
\expandafter\def\csname cvn@g1.TPR_calibrated|timbre|payload10|P3+A|calibration\endcsname{68}
\expandafter\def\csname cvd@g1.TPR_calibrated|timbre|payload10|P3+A|calibration\endcsname{300}
\expandafter\def\csname cv@g1.TPR_calibrated|timbre|payload10|P3|appraisal\endcsname{0.36}
\expandafter\def\csname cvlo@g1.TPR_calibrated|timbre|payload10|P3|appraisal\endcsname{30.3}
\expandafter\def\csname cvhi@g1.TPR_calibrated|timbre|payload10|P3|appraisal\endcsname{41.8}
\expandafter\def\csname cvn@g1.TPR_calibrated|timbre|payload10|P3|appraisal\endcsname{108}
\expandafter\def\csname cvd@g1.TPR_calibrated|timbre|payload10|P3|appraisal\endcsname{300}
\expandafter\def\csname cv@g1.TPR_calibrated|timbre|payload10|P3|calibration\endcsname{0.31}
\expandafter\def\csname cvlo@g1.TPR_calibrated|timbre|payload10|P3|calibration\endcsname{25.8}
\expandafter\def\csname cvhi@g1.TPR_calibrated|timbre|payload10|P3|calibration\endcsname{36.0}
\expandafter\def\csname cvn@g1.TPR_calibrated|timbre|payload10|P3|calibration\endcsname{93}
\expandafter\def\csname cvd@g1.TPR_calibrated|timbre|payload10|P3|calibration\endcsname{300}
\expandafter\def\csname cv@g1.TPR_calibrated|timbre|payload10|P4a+A|appraisal\endcsname{0.08}
\expandafter\def\csname cvlo@g1.TPR_calibrated|timbre|payload10|P4a+A|appraisal\endcsname{5.0}
\expandafter\def\csname cvhi@g1.TPR_calibrated|timbre|payload10|P4a+A|appraisal\endcsname{11.6}
\expandafter\def\csname cvn@g1.TPR_calibrated|timbre|payload10|P4a+A|appraisal\endcsname{24}
\expandafter\def\csname cvd@g1.TPR_calibrated|timbre|payload10|P4a+A|appraisal\endcsname{300}
\expandafter\def\csname cv@g1.TPR_calibrated|timbre|payload10|P4a+A|calibration\endcsname{0.04}
\expandafter\def\csname cvlo@g1.TPR_calibrated|timbre|payload10|P4a+A|calibration\endcsname{2.0}
\expandafter\def\csname cvhi@g1.TPR_calibrated|timbre|payload10|P4a+A|calibration\endcsname{6.0}
\expandafter\def\csname cvn@g1.TPR_calibrated|timbre|payload10|P4a+A|calibration\endcsname{12}
\expandafter\def\csname cvd@g1.TPR_calibrated|timbre|payload10|P4a+A|calibration\endcsname{300}
\expandafter\def\csname cv@g1.TPR_calibrated|timbre|payload10|P4a|appraisal\endcsname{0.0967}
\expandafter\def\csname cvlo@g1.TPR_calibrated|timbre|payload10|P4a|appraisal\endcsname{5.8}
\expandafter\def\csname cvhi@g1.TPR_calibrated|timbre|payload10|P4a|appraisal\endcsname{14.1}
\expandafter\def\csname cvn@g1.TPR_calibrated|timbre|payload10|P4a|appraisal\endcsname{29}
\expandafter\def\csname cvd@g1.TPR_calibrated|timbre|payload10|P4a|appraisal\endcsname{300}
\expandafter\def\csname cv@g1.TPR_calibrated|timbre|payload10|P4a|calibration\endcsname{0.1}
\expandafter\def\csname cvlo@g1.TPR_calibrated|timbre|payload10|P4a|calibration\endcsname{6.7}
\expandafter\def\csname cvhi@g1.TPR_calibrated|timbre|payload10|P4a|calibration\endcsname{13.4}
\expandafter\def\csname cvn@g1.TPR_calibrated|timbre|payload10|P4a|calibration\endcsname{30}
\expandafter\def\csname cvd@g1.TPR_calibrated|timbre|payload10|P4a|calibration\endcsname{300}
\expandafter\def\csname cv@g1.TPR_calibrated|wavmark|payload16|C0|appraisal\endcsname{1}
\expandafter\def\csname cvlo@g1.TPR_calibrated|wavmark|payload16|C0|appraisal\endcsname{100.0}
\expandafter\def\csname cvhi@g1.TPR_calibrated|wavmark|payload16|C0|appraisal\endcsname{100.0}
\expandafter\def\csname cvn@g1.TPR_calibrated|wavmark|payload16|C0|appraisal\endcsname{300}
\expandafter\def\csname cvd@g1.TPR_calibrated|wavmark|payload16|C0|appraisal\endcsname{300}
\expandafter\def\csname cv@g1.TPR_calibrated|wavmark|payload16|C0|calibration\endcsname{1}
\expandafter\def\csname cvlo@g1.TPR_calibrated|wavmark|payload16|C0|calibration\endcsname{100.0}
\expandafter\def\csname cvhi@g1.TPR_calibrated|wavmark|payload16|C0|calibration\endcsname{100.0}
\expandafter\def\csname cvn@g1.TPR_calibrated|wavmark|payload16|C0|calibration\endcsname{300}
\expandafter\def\csname cvd@g1.TPR_calibrated|wavmark|payload16|C0|calibration\endcsname{300}
\expandafter\def\csname cv@g1.TPR_calibrated|wavmark|payload16|P1+A|appraisal\endcsname{0.0767}
\expandafter\def\csname cvlo@g1.TPR_calibrated|wavmark|payload16|P1+A|appraisal\endcsname{4.6}
\expandafter\def\csname cvhi@g1.TPR_calibrated|wavmark|payload16|P1+A|appraisal\endcsname{11.2}
\expandafter\def\csname cvn@g1.TPR_calibrated|wavmark|payload16|P1+A|appraisal\endcsname{23}
\expandafter\def\csname cvd@g1.TPR_calibrated|wavmark|payload16|P1+A|appraisal\endcsname{300}
\expandafter\def\csname cv@g1.TPR_calibrated|wavmark|payload16|P1+A|calibration\endcsname{0.0667}
\expandafter\def\csname cvlo@g1.TPR_calibrated|wavmark|payload16|P1+A|calibration\endcsname{3.6}
\expandafter\def\csname cvhi@g1.TPR_calibrated|wavmark|payload16|P1+A|calibration\endcsname{10.3}
\expandafter\def\csname cvn@g1.TPR_calibrated|wavmark|payload16|P1+A|calibration\endcsname{20}
\expandafter\def\csname cvd@g1.TPR_calibrated|wavmark|payload16|P1+A|calibration\endcsname{300}
\expandafter\def\csname cv@g1.TPR_calibrated|wavmark|payload16|P1|appraisal\endcsname{0.427}
\expandafter\def\csname cvlo@g1.TPR_calibrated|wavmark|payload16|P1|appraisal\endcsname{35.6}
\expandafter\def\csname cvhi@g1.TPR_calibrated|wavmark|payload16|P1|appraisal\endcsname{49.2}
\expandafter\def\csname cvn@g1.TPR_calibrated|wavmark|payload16|P1|appraisal\endcsname{128}
\expandafter\def\csname cvd@g1.TPR_calibrated|wavmark|payload16|P1|appraisal\endcsname{300}
\expandafter\def\csname cv@g1.TPR_calibrated|wavmark|payload16|P1|calibration\endcsname{0.397}
\expandafter\def\csname cvlo@g1.TPR_calibrated|wavmark|payload16|P1|calibration\endcsname{34.4}
\expandafter\def\csname cvhi@g1.TPR_calibrated|wavmark|payload16|P1|calibration\endcsname{45.0}
\expandafter\def\csname cvn@g1.TPR_calibrated|wavmark|payload16|P1|calibration\endcsname{119}
\expandafter\def\csname cvd@g1.TPR_calibrated|wavmark|payload16|P1|calibration\endcsname{300}
\expandafter\def\csname cv@g1.TPR_calibrated|wavmark|payload16|P2+A|appraisal\endcsname{0.0033}
\expandafter\def\csname cvlo@g1.TPR_calibrated|wavmark|payload16|P2+A|appraisal\endcsname{0.0}
\expandafter\def\csname cvhi@g1.TPR_calibrated|wavmark|payload16|P2+A|appraisal\endcsname{1.0}
\expandafter\def\csname cvn@g1.TPR_calibrated|wavmark|payload16|P2+A|appraisal\endcsname{1}
\expandafter\def\csname cvd@g1.TPR_calibrated|wavmark|payload16|P2+A|appraisal\endcsname{300}
\expandafter\def\csname cv@g1.TPR_calibrated|wavmark|payload16|P2+A|calibration\endcsname{0.0033}
\expandafter\def\csname cvlo@g1.TPR_calibrated|wavmark|payload16|P2+A|calibration\endcsname{0.0}
\expandafter\def\csname cvhi@g1.TPR_calibrated|wavmark|payload16|P2+A|calibration\endcsname{1.0}
\expandafter\def\csname cvn@g1.TPR_calibrated|wavmark|payload16|P2+A|calibration\endcsname{1}
\expandafter\def\csname cvd@g1.TPR_calibrated|wavmark|payload16|P2+A|calibration\endcsname{300}
\expandafter\def\csname cv@g1.TPR_calibrated|wavmark|payload16|P2|appraisal\endcsname{0.15}
\expandafter\def\csname cvlo@g1.TPR_calibrated|wavmark|payload16|P2|appraisal\endcsname{11.0}
\expandafter\def\csname cvhi@g1.TPR_calibrated|wavmark|payload16|P2|appraisal\endcsname{19.1}
\expandafter\def\csname cvn@g1.TPR_calibrated|wavmark|payload16|P2|appraisal\endcsname{45}
\expandafter\def\csname cvd@g1.TPR_calibrated|wavmark|payload16|P2|appraisal\endcsname{300}
\expandafter\def\csname cv@g1.TPR_calibrated|wavmark|payload16|P2|calibration\endcsname{0.163}
\expandafter\def\csname cvlo@g1.TPR_calibrated|wavmark|payload16|P2|calibration\endcsname{12.4}
\expandafter\def\csname cvhi@g1.TPR_calibrated|wavmark|payload16|P2|calibration\endcsname{20.4}
\expandafter\def\csname cvn@g1.TPR_calibrated|wavmark|payload16|P2|calibration\endcsname{49}
\expandafter\def\csname cvd@g1.TPR_calibrated|wavmark|payload16|P2|calibration\endcsname{300}
\expandafter\def\csname cv@g1.TPR_calibrated|wavmark|payload16|P3+A|appraisal\endcsname{0.0133}
\expandafter\def\csname cvlo@g1.TPR_calibrated|wavmark|payload16|P3+A|appraisal\endcsname{0.3}
\expandafter\def\csname cvhi@g1.TPR_calibrated|wavmark|payload16|P3+A|appraisal\endcsname{2.7}
\expandafter\def\csname cvn@g1.TPR_calibrated|wavmark|payload16|P3+A|appraisal\endcsname{4}
\expandafter\def\csname cvd@g1.TPR_calibrated|wavmark|payload16|P3+A|appraisal\endcsname{300}
\expandafter\def\csname cv@g1.TPR_calibrated|wavmark|payload16|P3+A|calibration\endcsname{0.0067}
\expandafter\def\csname cvlo@g1.TPR_calibrated|wavmark|payload16|P3+A|calibration\endcsname{0.0}
\expandafter\def\csname cvhi@g1.TPR_calibrated|wavmark|payload16|P3+A|calibration\endcsname{1.7}
\expandafter\def\csname cvn@g1.TPR_calibrated|wavmark|payload16|P3+A|calibration\endcsname{2}
\expandafter\def\csname cvd@g1.TPR_calibrated|wavmark|payload16|P3+A|calibration\endcsname{300}
\expandafter\def\csname cv@g1.TPR_calibrated|wavmark|payload16|P3|appraisal\endcsname{0.0533}
\expandafter\def\csname cvlo@g1.TPR_calibrated|wavmark|payload16|P3|appraisal\endcsname{2.7}
\expandafter\def\csname cvhi@g1.TPR_calibrated|wavmark|payload16|P3|appraisal\endcsname{8.4}
\expandafter\def\csname cvn@g1.TPR_calibrated|wavmark|payload16|P3|appraisal\endcsname{16}
\expandafter\def\csname cvd@g1.TPR_calibrated|wavmark|payload16|P3|appraisal\endcsname{300}
\expandafter\def\csname cv@g1.TPR_calibrated|wavmark|payload16|P3|calibration\endcsname{0.03}
\expandafter\def\csname cvlo@g1.TPR_calibrated|wavmark|payload16|P3|calibration\endcsname{0.7}
\expandafter\def\csname cvhi@g1.TPR_calibrated|wavmark|payload16|P3|calibration\endcsname{5.7}
\expandafter\def\csname cvn@g1.TPR_calibrated|wavmark|payload16|P3|calibration\endcsname{9}
\expandafter\def\csname cvd@g1.TPR_calibrated|wavmark|payload16|P3|calibration\endcsname{300}
\expandafter\def\csname cv@g1.TPR_calibrated|wavmark|payload16|P4a+A|appraisal\endcsname{0}
\expandafter\def\csname cvlo@g1.TPR_calibrated|wavmark|payload16|P4a+A|appraisal\endcsname{0.0}
\expandafter\def\csname cvhi@g1.TPR_calibrated|wavmark|payload16|P4a+A|appraisal\endcsname{0.0}
\expandafter\def\csname cvn@g1.TPR_calibrated|wavmark|payload16|P4a+A|appraisal\endcsname{0}
\expandafter\def\csname cvd@g1.TPR_calibrated|wavmark|payload16|P4a+A|appraisal\endcsname{300}
\expandafter\def\csname cv@g1.TPR_calibrated|wavmark|payload16|P4a+A|calibration\endcsname{0}
\expandafter\def\csname cvlo@g1.TPR_calibrated|wavmark|payload16|P4a+A|calibration\endcsname{0.0}
\expandafter\def\csname cvhi@g1.TPR_calibrated|wavmark|payload16|P4a+A|calibration\endcsname{0.0}
\expandafter\def\csname cvn@g1.TPR_calibrated|wavmark|payload16|P4a+A|calibration\endcsname{0}
\expandafter\def\csname cvd@g1.TPR_calibrated|wavmark|payload16|P4a+A|calibration\endcsname{300}
\expandafter\def\csname cv@g1.TPR_calibrated|wavmark|payload16|P4a|appraisal\endcsname{0}
\expandafter\def\csname cvlo@g1.TPR_calibrated|wavmark|payload16|P4a|appraisal\endcsname{0.0}
\expandafter\def\csname cvhi@g1.TPR_calibrated|wavmark|payload16|P4a|appraisal\endcsname{0.0}
\expandafter\def\csname cvn@g1.TPR_calibrated|wavmark|payload16|P4a|appraisal\endcsname{0}
\expandafter\def\csname cvd@g1.TPR_calibrated|wavmark|payload16|P4a|appraisal\endcsname{300}
\expandafter\def\csname cv@g1.TPR_calibrated|wavmark|payload16|P4a|calibration\endcsname{0}
\expandafter\def\csname cvlo@g1.TPR_calibrated|wavmark|payload16|P4a|calibration\endcsname{0.0}
\expandafter\def\csname cvhi@g1.TPR_calibrated|wavmark|payload16|P4a|calibration\endcsname{0.0}
\expandafter\def\csname cvn@g1.TPR_calibrated|wavmark|payload16|P4a|calibration\endcsname{0}
\expandafter\def\csname cvd@g1.TPR_calibrated|wavmark|payload16|P4a|calibration\endcsname{300}
\expandafter\def\csname cv@g1.TPR_default|audioseal_base_a0.5|C0|appraisal\endcsname{1}
\expandafter\def\csname cvlo@g1.TPR_default|audioseal_base_a0.5|C0|appraisal\endcsname{100.0}
\expandafter\def\csname cvhi@g1.TPR_default|audioseal_base_a0.5|C0|appraisal\endcsname{100.0}
\expandafter\def\csname cvn@g1.TPR_default|audioseal_base_a0.5|C0|appraisal\endcsname{300}
\expandafter\def\csname cvd@g1.TPR_default|audioseal_base_a0.5|C0|appraisal\endcsname{300}
\expandafter\def\csname cv@g1.TPR_default|audioseal_base_a0.5|C0|calibration\endcsname{1}
\expandafter\def\csname cvlo@g1.TPR_default|audioseal_base_a0.5|C0|calibration\endcsname{100.0}
\expandafter\def\csname cvhi@g1.TPR_default|audioseal_base_a0.5|C0|calibration\endcsname{100.0}
\expandafter\def\csname cvn@g1.TPR_default|audioseal_base_a0.5|C0|calibration\endcsname{300}
\expandafter\def\csname cvd@g1.TPR_default|audioseal_base_a0.5|C0|calibration\endcsname{300}
\expandafter\def\csname cv@g1.TPR_default|audioseal_base_a0.5|P1+A|appraisal\endcsname{0}
\expandafter\def\csname cvlo@g1.TPR_default|audioseal_base_a0.5|P1+A|appraisal\endcsname{0.0}
\expandafter\def\csname cvhi@g1.TPR_default|audioseal_base_a0.5|P1+A|appraisal\endcsname{0.0}
\expandafter\def\csname cvn@g1.TPR_default|audioseal_base_a0.5|P1+A|appraisal\endcsname{0}
\expandafter\def\csname cvd@g1.TPR_default|audioseal_base_a0.5|P1+A|appraisal\endcsname{300}
\expandafter\def\csname cv@g1.TPR_default|audioseal_base_a0.5|P1+A|calibration\endcsname{0}
\expandafter\def\csname cvlo@g1.TPR_default|audioseal_base_a0.5|P1+A|calibration\endcsname{0.0}
\expandafter\def\csname cvhi@g1.TPR_default|audioseal_base_a0.5|P1+A|calibration\endcsname{0.0}
\expandafter\def\csname cvn@g1.TPR_default|audioseal_base_a0.5|P1+A|calibration\endcsname{0}
\expandafter\def\csname cvd@g1.TPR_default|audioseal_base_a0.5|P1+A|calibration\endcsname{300}
\expandafter\def\csname cv@g1.TPR_default|audioseal_base_a0.5|P1|appraisal\endcsname{0}
\expandafter\def\csname cvlo@g1.TPR_default|audioseal_base_a0.5|P1|appraisal\endcsname{0.0}
\expandafter\def\csname cvhi@g1.TPR_default|audioseal_base_a0.5|P1|appraisal\endcsname{0.0}
\expandafter\def\csname cvn@g1.TPR_default|audioseal_base_a0.5|P1|appraisal\endcsname{0}
\expandafter\def\csname cvd@g1.TPR_default|audioseal_base_a0.5|P1|appraisal\endcsname{300}
\expandafter\def\csname cv@g1.TPR_default|audioseal_base_a0.5|P1|calibration\endcsname{0}
\expandafter\def\csname cvlo@g1.TPR_default|audioseal_base_a0.5|P1|calibration\endcsname{0.0}
\expandafter\def\csname cvhi@g1.TPR_default|audioseal_base_a0.5|P1|calibration\endcsname{0.0}
\expandafter\def\csname cvn@g1.TPR_default|audioseal_base_a0.5|P1|calibration\endcsname{0}
\expandafter\def\csname cvd@g1.TPR_default|audioseal_base_a0.5|P1|calibration\endcsname{300}
\expandafter\def\csname cv@g1.TPR_default|audioseal_base_a0.5|P2+A|appraisal\endcsname{0}
\expandafter\def\csname cvlo@g1.TPR_default|audioseal_base_a0.5|P2+A|appraisal\endcsname{0.0}
\expandafter\def\csname cvhi@g1.TPR_default|audioseal_base_a0.5|P2+A|appraisal\endcsname{0.0}
\expandafter\def\csname cvn@g1.TPR_default|audioseal_base_a0.5|P2+A|appraisal\endcsname{0}
\expandafter\def\csname cvd@g1.TPR_default|audioseal_base_a0.5|P2+A|appraisal\endcsname{300}
\expandafter\def\csname cv@g1.TPR_default|audioseal_base_a0.5|P2+A|calibration\endcsname{0}
\expandafter\def\csname cvlo@g1.TPR_default|audioseal_base_a0.5|P2+A|calibration\endcsname{0.0}
\expandafter\def\csname cvhi@g1.TPR_default|audioseal_base_a0.5|P2+A|calibration\endcsname{0.0}
\expandafter\def\csname cvn@g1.TPR_default|audioseal_base_a0.5|P2+A|calibration\endcsname{0}
\expandafter\def\csname cvd@g1.TPR_default|audioseal_base_a0.5|P2+A|calibration\endcsname{300}
\expandafter\def\csname cv@g1.TPR_default|audioseal_base_a0.5|P2|appraisal\endcsname{0}
\expandafter\def\csname cvlo@g1.TPR_default|audioseal_base_a0.5|P2|appraisal\endcsname{0.0}
\expandafter\def\csname cvhi@g1.TPR_default|audioseal_base_a0.5|P2|appraisal\endcsname{0.0}
\expandafter\def\csname cvn@g1.TPR_default|audioseal_base_a0.5|P2|appraisal\endcsname{0}
\expandafter\def\csname cvd@g1.TPR_default|audioseal_base_a0.5|P2|appraisal\endcsname{300}
\expandafter\def\csname cv@g1.TPR_default|audioseal_base_a0.5|P2|calibration\endcsname{0.0067}
\expandafter\def\csname cvlo@g1.TPR_default|audioseal_base_a0.5|P2|calibration\endcsname{0.0}
\expandafter\def\csname cvhi@g1.TPR_default|audioseal_base_a0.5|P2|calibration\endcsname{1.7}
\expandafter\def\csname cvn@g1.TPR_default|audioseal_base_a0.5|P2|calibration\endcsname{2}
\expandafter\def\csname cvd@g1.TPR_default|audioseal_base_a0.5|P2|calibration\endcsname{300}
\expandafter\def\csname cv@g1.TPR_default|audioseal_base_a0.5|P3+A|appraisal\endcsname{0}
\expandafter\def\csname cvlo@g1.TPR_default|audioseal_base_a0.5|P3+A|appraisal\endcsname{0.0}
\expandafter\def\csname cvhi@g1.TPR_default|audioseal_base_a0.5|P3+A|appraisal\endcsname{0.0}
\expandafter\def\csname cvn@g1.TPR_default|audioseal_base_a0.5|P3+A|appraisal\endcsname{0}
\expandafter\def\csname cvd@g1.TPR_default|audioseal_base_a0.5|P3+A|appraisal\endcsname{300}
\expandafter\def\csname cv@g1.TPR_default|audioseal_base_a0.5|P3+A|calibration\endcsname{0}
\expandafter\def\csname cvlo@g1.TPR_default|audioseal_base_a0.5|P3+A|calibration\endcsname{0.0}
\expandafter\def\csname cvhi@g1.TPR_default|audioseal_base_a0.5|P3+A|calibration\endcsname{0.0}
\expandafter\def\csname cvn@g1.TPR_default|audioseal_base_a0.5|P3+A|calibration\endcsname{0}
\expandafter\def\csname cvd@g1.TPR_default|audioseal_base_a0.5|P3+A|calibration\endcsname{300}
\expandafter\def\csname cv@g1.TPR_default|audioseal_base_a0.5|P3|appraisal\endcsname{0}
\expandafter\def\csname cvlo@g1.TPR_default|audioseal_base_a0.5|P3|appraisal\endcsname{0.0}
\expandafter\def\csname cvhi@g1.TPR_default|audioseal_base_a0.5|P3|appraisal\endcsname{0.0}
\expandafter\def\csname cvn@g1.TPR_default|audioseal_base_a0.5|P3|appraisal\endcsname{0}
\expandafter\def\csname cvd@g1.TPR_default|audioseal_base_a0.5|P3|appraisal\endcsname{300}
\expandafter\def\csname cv@g1.TPR_default|audioseal_base_a0.5|P3|calibration\endcsname{0}
\expandafter\def\csname cvlo@g1.TPR_default|audioseal_base_a0.5|P3|calibration\endcsname{0.0}
\expandafter\def\csname cvhi@g1.TPR_default|audioseal_base_a0.5|P3|calibration\endcsname{0.0}
\expandafter\def\csname cvn@g1.TPR_default|audioseal_base_a0.5|P3|calibration\endcsname{0}
\expandafter\def\csname cvd@g1.TPR_default|audioseal_base_a0.5|P3|calibration\endcsname{300}
\expandafter\def\csname cv@g1.TPR_default|audioseal_base_a0.5|P4a+A|appraisal\endcsname{0}
\expandafter\def\csname cvlo@g1.TPR_default|audioseal_base_a0.5|P4a+A|appraisal\endcsname{0.0}
\expandafter\def\csname cvhi@g1.TPR_default|audioseal_base_a0.5|P4a+A|appraisal\endcsname{0.0}
\expandafter\def\csname cvn@g1.TPR_default|audioseal_base_a0.5|P4a+A|appraisal\endcsname{0}
\expandafter\def\csname cvd@g1.TPR_default|audioseal_base_a0.5|P4a+A|appraisal\endcsname{300}
\expandafter\def\csname cv@g1.TPR_default|audioseal_base_a0.5|P4a+A|calibration\endcsname{0}
\expandafter\def\csname cvlo@g1.TPR_default|audioseal_base_a0.5|P4a+A|calibration\endcsname{0.0}
\expandafter\def\csname cvhi@g1.TPR_default|audioseal_base_a0.5|P4a+A|calibration\endcsname{0.0}
\expandafter\def\csname cvn@g1.TPR_default|audioseal_base_a0.5|P4a+A|calibration\endcsname{0}
\expandafter\def\csname cvd@g1.TPR_default|audioseal_base_a0.5|P4a+A|calibration\endcsname{300}
\expandafter\def\csname cv@g1.TPR_default|audioseal_base_a0.5|P4a|appraisal\endcsname{0}
\expandafter\def\csname cvlo@g1.TPR_default|audioseal_base_a0.5|P4a|appraisal\endcsname{0.0}
\expandafter\def\csname cvhi@g1.TPR_default|audioseal_base_a0.5|P4a|appraisal\endcsname{0.0}
\expandafter\def\csname cvn@g1.TPR_default|audioseal_base_a0.5|P4a|appraisal\endcsname{0}
\expandafter\def\csname cvd@g1.TPR_default|audioseal_base_a0.5|P4a|appraisal\endcsname{300}
\expandafter\def\csname cv@g1.TPR_default|audioseal_base_a0.5|P4a|calibration\endcsname{0}
\expandafter\def\csname cvlo@g1.TPR_default|audioseal_base_a0.5|P4a|calibration\endcsname{0.0}
\expandafter\def\csname cvhi@g1.TPR_default|audioseal_base_a0.5|P4a|calibration\endcsname{0.0}
\expandafter\def\csname cvn@g1.TPR_default|audioseal_base_a0.5|P4a|calibration\endcsname{0}
\expandafter\def\csname cvd@g1.TPR_default|audioseal_base_a0.5|P4a|calibration\endcsname{300}
\expandafter\def\csname cv@g1.TPR_default|audioseal_base_a0.5|clean|appraisal\endcsname{1}
\expandafter\def\csname cvlo@g1.TPR_default|audioseal_base_a0.5|clean|appraisal\endcsname{100.0}
\expandafter\def\csname cvhi@g1.TPR_default|audioseal_base_a0.5|clean|appraisal\endcsname{100.0}
\expandafter\def\csname cvn@g1.TPR_default|audioseal_base_a0.5|clean|appraisal\endcsname{300}
\expandafter\def\csname cvd@g1.TPR_default|audioseal_base_a0.5|clean|appraisal\endcsname{300}
\expandafter\def\csname cv@g1.TPR_default|audioseal_base_a0.5|clean|calibration\endcsname{1}
\expandafter\def\csname cvlo@g1.TPR_default|audioseal_base_a0.5|clean|calibration\endcsname{100.0}
\expandafter\def\csname cvhi@g1.TPR_default|audioseal_base_a0.5|clean|calibration\endcsname{100.0}
\expandafter\def\csname cvn@g1.TPR_default|audioseal_base_a0.5|clean|calibration\endcsname{300}
\expandafter\def\csname cvd@g1.TPR_default|audioseal_base_a0.5|clean|calibration\endcsname{300}
\expandafter\def\csname cv@g1.TPR_default|audioseal_base|C0+A|appraisal\endcsname{0.703}
\expandafter\def\csname cvlo@g1.TPR_default|audioseal_base|C0+A|appraisal\endcsname{64.3}
\expandafter\def\csname cvhi@g1.TPR_default|audioseal_base|C0+A|appraisal\endcsname{76.7}
\expandafter\def\csname cvn@g1.TPR_default|audioseal_base|C0+A|appraisal\endcsname{211}
\expandafter\def\csname cvd@g1.TPR_default|audioseal_base|C0+A|appraisal\endcsname{300}
\expandafter\def\csname cv@g1.TPR_default|audioseal_base|C0+A|calibration\endcsname{0.65}
\expandafter\def\csname cvlo@g1.TPR_default|audioseal_base|C0+A|calibration\endcsname{58.9}
\expandafter\def\csname cvhi@g1.TPR_default|audioseal_base|C0+A|calibration\endcsname{70.9}
\expandafter\def\csname cvn@g1.TPR_default|audioseal_base|C0+A|calibration\endcsname{195}
\expandafter\def\csname cvd@g1.TPR_default|audioseal_base|C0+A|calibration\endcsname{300}
\expandafter\def\csname cv@g1.TPR_default|audioseal_base|C0|appraisal\endcsname{1}
\expandafter\def\csname cvlo@g1.TPR_default|audioseal_base|C0|appraisal\endcsname{100.0}
\expandafter\def\csname cvhi@g1.TPR_default|audioseal_base|C0|appraisal\endcsname{100.0}
\expandafter\def\csname cvn@g1.TPR_default|audioseal_base|C0|appraisal\endcsname{300}
\expandafter\def\csname cvd@g1.TPR_default|audioseal_base|C0|appraisal\endcsname{300}
\expandafter\def\csname cv@g1.TPR_default|audioseal_base|C0|calibration\endcsname{1}
\expandafter\def\csname cvlo@g1.TPR_default|audioseal_base|C0|calibration\endcsname{100.0}
\expandafter\def\csname cvhi@g1.TPR_default|audioseal_base|C0|calibration\endcsname{100.0}
\expandafter\def\csname cvn@g1.TPR_default|audioseal_base|C0|calibration\endcsname{300}
\expandafter\def\csname cvd@g1.TPR_default|audioseal_base|C0|calibration\endcsname{300}
\expandafter\def\csname cv@g1.TPR_default|audioseal_base|C1a|appraisal\endcsname{1}
\expandafter\def\csname cvlo@g1.TPR_default|audioseal_base|C1a|appraisal\endcsname{100.0}
\expandafter\def\csname cvhi@g1.TPR_default|audioseal_base|C1a|appraisal\endcsname{100.0}
\expandafter\def\csname cvn@g1.TPR_default|audioseal_base|C1a|appraisal\endcsname{300}
\expandafter\def\csname cvd@g1.TPR_default|audioseal_base|C1a|appraisal\endcsname{300}
\expandafter\def\csname cv@g1.TPR_default|audioseal_base|C1a|calibration\endcsname{1}
\expandafter\def\csname cvlo@g1.TPR_default|audioseal_base|C1a|calibration\endcsname{100.0}
\expandafter\def\csname cvhi@g1.TPR_default|audioseal_base|C1a|calibration\endcsname{100.0}
\expandafter\def\csname cvn@g1.TPR_default|audioseal_base|C1a|calibration\endcsname{300}
\expandafter\def\csname cvd@g1.TPR_default|audioseal_base|C1a|calibration\endcsname{300}
\expandafter\def\csname cv@g1.TPR_default|audioseal_base|C1b+A|appraisal\endcsname{0.623}
\expandafter\def\csname cvlo@g1.TPR_default|audioseal_base|C1b+A|appraisal\endcsname{55.9}
\expandafter\def\csname cvhi@g1.TPR_default|audioseal_base|C1b+A|appraisal\endcsname{68.8}
\expandafter\def\csname cvn@g1.TPR_default|audioseal_base|C1b+A|appraisal\endcsname{187}
\expandafter\def\csname cvd@g1.TPR_default|audioseal_base|C1b+A|appraisal\endcsname{300}
\expandafter\def\csname cv@g1.TPR_default|audioseal_base|C1b+A|calibration\endcsname{0.583}
\expandafter\def\csname cvlo@g1.TPR_default|audioseal_base|C1b+A|calibration\endcsname{52.2}
\expandafter\def\csname cvhi@g1.TPR_default|audioseal_base|C1b+A|calibration\endcsname{64.1}
\expandafter\def\csname cvn@g1.TPR_default|audioseal_base|C1b+A|calibration\endcsname{175}
\expandafter\def\csname cvd@g1.TPR_default|audioseal_base|C1b+A|calibration\endcsname{300}
\expandafter\def\csname cv@g1.TPR_default|audioseal_base|C1b|appraisal\endcsname{1}
\expandafter\def\csname cvlo@g1.TPR_default|audioseal_base|C1b|appraisal\endcsname{100.0}
\expandafter\def\csname cvhi@g1.TPR_default|audioseal_base|C1b|appraisal\endcsname{100.0}
\expandafter\def\csname cvn@g1.TPR_default|audioseal_base|C1b|appraisal\endcsname{300}
\expandafter\def\csname cvd@g1.TPR_default|audioseal_base|C1b|appraisal\endcsname{300}
\expandafter\def\csname cv@g1.TPR_default|audioseal_base|C1b|calibration\endcsname{1}
\expandafter\def\csname cvlo@g1.TPR_default|audioseal_base|C1b|calibration\endcsname{100.0}
\expandafter\def\csname cvhi@g1.TPR_default|audioseal_base|C1b|calibration\endcsname{100.0}
\expandafter\def\csname cvn@g1.TPR_default|audioseal_base|C1b|calibration\endcsname{300}
\expandafter\def\csname cvd@g1.TPR_default|audioseal_base|C1b|calibration\endcsname{300}
\expandafter\def\csname cv@g1.TPR_default|audioseal_base|O16|appraisal\endcsname{0.34}
\expandafter\def\csname cvlo@g1.TPR_default|audioseal_base|O16|appraisal\endcsname{28.6}
\expandafter\def\csname cvhi@g1.TPR_default|audioseal_base|O16|appraisal\endcsname{39.5}
\expandafter\def\csname cvn@g1.TPR_default|audioseal_base|O16|appraisal\endcsname{102}
\expandafter\def\csname cvd@g1.TPR_default|audioseal_base|O16|appraisal\endcsname{300}
\expandafter\def\csname cv@g1.TPR_default|audioseal_base|O16|calibration\endcsname{0.39}
\expandafter\def\csname cvlo@g1.TPR_default|audioseal_base|O16|calibration\endcsname{33.0}
\expandafter\def\csname cvhi@g1.TPR_default|audioseal_base|O16|calibration\endcsname{44.7}
\expandafter\def\csname cvn@g1.TPR_default|audioseal_base|O16|calibration\endcsname{117}
\expandafter\def\csname cvd@g1.TPR_default|audioseal_base|O16|calibration\endcsname{300}
\expandafter\def\csname cv@g1.TPR_default|audioseal_base|P1+A|appraisal\endcsname{0.0033}
\expandafter\def\csname cvlo@g1.TPR_default|audioseal_base|P1+A|appraisal\endcsname{0.0}
\expandafter\def\csname cvhi@g1.TPR_default|audioseal_base|P1+A|appraisal\endcsname{1.0}
\expandafter\def\csname cvn@g1.TPR_default|audioseal_base|P1+A|appraisal\endcsname{1}
\expandafter\def\csname cvd@g1.TPR_default|audioseal_base|P1+A|appraisal\endcsname{300}
\expandafter\def\csname cv@g1.TPR_default|audioseal_base|P1+A|calibration\endcsname{0}
\expandafter\def\csname cvlo@g1.TPR_default|audioseal_base|P1+A|calibration\endcsname{0.0}
\expandafter\def\csname cvhi@g1.TPR_default|audioseal_base|P1+A|calibration\endcsname{0.0}
\expandafter\def\csname cvn@g1.TPR_default|audioseal_base|P1+A|calibration\endcsname{0}
\expandafter\def\csname cvd@g1.TPR_default|audioseal_base|P1+A|calibration\endcsname{300}
\expandafter\def\csname cv@g1.TPR_default|audioseal_base|P1|appraisal\endcsname{0.0333}
\expandafter\def\csname cvlo@g1.TPR_default|audioseal_base|P1|appraisal\endcsname{1.7}
\expandafter\def\csname cvhi@g1.TPR_default|audioseal_base|P1|appraisal\endcsname{5.3}
\expandafter\def\csname cvn@g1.TPR_default|audioseal_base|P1|appraisal\endcsname{10}
\expandafter\def\csname cvd@g1.TPR_default|audioseal_base|P1|appraisal\endcsname{300}
\expandafter\def\csname cv@g1.TPR_default|audioseal_base|P1|calibration\endcsname{0.03}
\expandafter\def\csname cvlo@g1.TPR_default|audioseal_base|P1|calibration\endcsname{1.0}
\expandafter\def\csname cvhi@g1.TPR_default|audioseal_base|P1|calibration\endcsname{5.6}
\expandafter\def\csname cvn@g1.TPR_default|audioseal_base|P1|calibration\endcsname{9}
\expandafter\def\csname cvd@g1.TPR_default|audioseal_base|P1|calibration\endcsname{300}
\expandafter\def\csname cv@g1.TPR_default|audioseal_base|P2+A|appraisal\endcsname{0}
\expandafter\def\csname cvlo@g1.TPR_default|audioseal_base|P2+A|appraisal\endcsname{0.0}
\expandafter\def\csname cvhi@g1.TPR_default|audioseal_base|P2+A|appraisal\endcsname{0.0}
\expandafter\def\csname cvn@g1.TPR_default|audioseal_base|P2+A|appraisal\endcsname{0}
\expandafter\def\csname cvd@g1.TPR_default|audioseal_base|P2+A|appraisal\endcsname{300}
\expandafter\def\csname cv@g1.TPR_default|audioseal_base|P2+A|calibration\endcsname{0}
\expandafter\def\csname cvlo@g1.TPR_default|audioseal_base|P2+A|calibration\endcsname{0.0}
\expandafter\def\csname cvhi@g1.TPR_default|audioseal_base|P2+A|calibration\endcsname{0.0}
\expandafter\def\csname cvn@g1.TPR_default|audioseal_base|P2+A|calibration\endcsname{0}
\expandafter\def\csname cvd@g1.TPR_default|audioseal_base|P2+A|calibration\endcsname{300}
\expandafter\def\csname cv@g1.TPR_default|audioseal_base|P2|appraisal\endcsname{0.433}
\expandafter\def\csname cvlo@g1.TPR_default|audioseal_base|P2|appraisal\endcsname{36.0}
\expandafter\def\csname cvhi@g1.TPR_default|audioseal_base|P2|appraisal\endcsname{50.8}
\expandafter\def\csname cvn@g1.TPR_default|audioseal_base|P2|appraisal\endcsname{130}
\expandafter\def\csname cvd@g1.TPR_default|audioseal_base|P2|appraisal\endcsname{300}
\expandafter\def\csname cv@g1.TPR_default|audioseal_base|P2|calibration\endcsname{0.453}
\expandafter\def\csname cvlo@g1.TPR_default|audioseal_base|P2|calibration\endcsname{38.0}
\expandafter\def\csname cvhi@g1.TPR_default|audioseal_base|P2|calibration\endcsname{53.1}
\expandafter\def\csname cvn@g1.TPR_default|audioseal_base|P2|calibration\endcsname{136}
\expandafter\def\csname cvd@g1.TPR_default|audioseal_base|P2|calibration\endcsname{300}
\expandafter\def\csname cv@g1.TPR_default|audioseal_base|P3+A|appraisal\endcsname{0}
\expandafter\def\csname cvlo@g1.TPR_default|audioseal_base|P3+A|appraisal\endcsname{0.0}
\expandafter\def\csname cvhi@g1.TPR_default|audioseal_base|P3+A|appraisal\endcsname{0.0}
\expandafter\def\csname cvn@g1.TPR_default|audioseal_base|P3+A|appraisal\endcsname{0}
\expandafter\def\csname cvd@g1.TPR_default|audioseal_base|P3+A|appraisal\endcsname{300}
\expandafter\def\csname cv@g1.TPR_default|audioseal_base|P3+A|calibration\endcsname{0}
\expandafter\def\csname cvlo@g1.TPR_default|audioseal_base|P3+A|calibration\endcsname{0.0}
\expandafter\def\csname cvhi@g1.TPR_default|audioseal_base|P3+A|calibration\endcsname{0.0}
\expandafter\def\csname cvn@g1.TPR_default|audioseal_base|P3+A|calibration\endcsname{0}
\expandafter\def\csname cvd@g1.TPR_default|audioseal_base|P3+A|calibration\endcsname{300}
\expandafter\def\csname cv@g1.TPR_default|audioseal_base|P3|appraisal\endcsname{0.04}
\expandafter\def\csname cvlo@g1.TPR_default|audioseal_base|P3|appraisal\endcsname{1.7}
\expandafter\def\csname cvhi@g1.TPR_default|audioseal_base|P3|appraisal\endcsname{6.6}
\expandafter\def\csname cvn@g1.TPR_default|audioseal_base|P3|appraisal\endcsname{12}
\expandafter\def\csname cvd@g1.TPR_default|audioseal_base|P3|appraisal\endcsname{300}
\expandafter\def\csname cv@g1.TPR_default|audioseal_base|P3|calibration\endcsname{0.0767}
\expandafter\def\csname cvlo@g1.TPR_default|audioseal_base|P3|calibration\endcsname{4.7}
\expandafter\def\csname cvhi@g1.TPR_default|audioseal_base|P3|calibration\endcsname{10.7}
\expandafter\def\csname cvn@g1.TPR_default|audioseal_base|P3|calibration\endcsname{23}
\expandafter\def\csname cvd@g1.TPR_default|audioseal_base|P3|calibration\endcsname{300}
\expandafter\def\csname cv@g1.TPR_default|audioseal_base|P4a+A|appraisal\endcsname{0}
\expandafter\def\csname cvlo@g1.TPR_default|audioseal_base|P4a+A|appraisal\endcsname{0.0}
\expandafter\def\csname cvhi@g1.TPR_default|audioseal_base|P4a+A|appraisal\endcsname{0.0}
\expandafter\def\csname cvn@g1.TPR_default|audioseal_base|P4a+A|appraisal\endcsname{0}
\expandafter\def\csname cvd@g1.TPR_default|audioseal_base|P4a+A|appraisal\endcsname{300}
\expandafter\def\csname cv@g1.TPR_default|audioseal_base|P4a+A|calibration\endcsname{0}
\expandafter\def\csname cvlo@g1.TPR_default|audioseal_base|P4a+A|calibration\endcsname{0.0}
\expandafter\def\csname cvhi@g1.TPR_default|audioseal_base|P4a+A|calibration\endcsname{0.0}
\expandafter\def\csname cvn@g1.TPR_default|audioseal_base|P4a+A|calibration\endcsname{0}
\expandafter\def\csname cvd@g1.TPR_default|audioseal_base|P4a+A|calibration\endcsname{300}
\expandafter\def\csname cv@g1.TPR_default|audioseal_base|P4a|appraisal\endcsname{0}
\expandafter\def\csname cvlo@g1.TPR_default|audioseal_base|P4a|appraisal\endcsname{0.0}
\expandafter\def\csname cvhi@g1.TPR_default|audioseal_base|P4a|appraisal\endcsname{0.0}
\expandafter\def\csname cvn@g1.TPR_default|audioseal_base|P4a|appraisal\endcsname{0}
\expandafter\def\csname cvd@g1.TPR_default|audioseal_base|P4a|appraisal\endcsname{300}
\expandafter\def\csname cv@g1.TPR_default|audioseal_base|P4a|calibration\endcsname{0}
\expandafter\def\csname cvlo@g1.TPR_default|audioseal_base|P4a|calibration\endcsname{0.0}
\expandafter\def\csname cvhi@g1.TPR_default|audioseal_base|P4a|calibration\endcsname{0.0}
\expandafter\def\csname cvn@g1.TPR_default|audioseal_base|P4a|calibration\endcsname{0}
\expandafter\def\csname cvd@g1.TPR_default|audioseal_base|P4a|calibration\endcsname{300}
\expandafter\def\csname cv@g1.TPR_default|audioseal_base|P5|appraisal\endcsname{0.103}
\expandafter\def\csname cvlo@g1.TPR_default|audioseal_base|P5|appraisal\endcsname{7.0}
\expandafter\def\csname cvhi@g1.TPR_default|audioseal_base|P5|appraisal\endcsname{14.2}
\expandafter\def\csname cvn@g1.TPR_default|audioseal_base|P5|appraisal\endcsname{31}
\expandafter\def\csname cvd@g1.TPR_default|audioseal_base|P5|appraisal\endcsname{300}
\expandafter\def\csname cv@g1.TPR_default|audioseal_base|P5|calibration\endcsname{0.11}
\expandafter\def\csname cvlo@g1.TPR_default|audioseal_base|P5|calibration\endcsname{7.7}
\expandafter\def\csname cvhi@g1.TPR_default|audioseal_base|P5|calibration\endcsname{14.4}
\expandafter\def\csname cvn@g1.TPR_default|audioseal_base|P5|calibration\endcsname{33}
\expandafter\def\csname cvd@g1.TPR_default|audioseal_base|P5|calibration\endcsname{300}
\expandafter\def\csname cv@g1.TPR_default|audioseal_base|R-NT|appraisal\endcsname{0.46}
\expandafter\def\csname cvlo@g1.TPR_default|audioseal_base|R-NT|appraisal\endcsname{40.1}
\expandafter\def\csname cvhi@g1.TPR_default|audioseal_base|R-NT|appraisal\endcsname{51.7}
\expandafter\def\csname cvn@g1.TPR_default|audioseal_base|R-NT|appraisal\endcsname{138}
\expandafter\def\csname cvd@g1.TPR_default|audioseal_base|R-NT|appraisal\endcsname{300}
\expandafter\def\csname cv@g1.TPR_default|audioseal_base|R-NT|calibration\endcsname{0.483}
\expandafter\def\csname cvlo@g1.TPR_default|audioseal_base|R-NT|calibration\endcsname{41.4}
\expandafter\def\csname cvhi@g1.TPR_default|audioseal_base|R-NT|calibration\endcsname{54.9}
\expandafter\def\csname cvn@g1.TPR_default|audioseal_base|R-NT|calibration\endcsname{145}
\expandafter\def\csname cvd@g1.TPR_default|audioseal_base|R-NT|calibration\endcsname{300}
\expandafter\def\csname cv@g1.TPR_default|audioseal_base|clean|appraisal\endcsname{1}
\expandafter\def\csname cvlo@g1.TPR_default|audioseal_base|clean|appraisal\endcsname{100.0}
\expandafter\def\csname cvhi@g1.TPR_default|audioseal_base|clean|appraisal\endcsname{100.0}
\expandafter\def\csname cvn@g1.TPR_default|audioseal_base|clean|appraisal\endcsname{300}
\expandafter\def\csname cvd@g1.TPR_default|audioseal_base|clean|appraisal\endcsname{300}
\expandafter\def\csname cv@g1.TPR_default|audioseal_base|clean|calibration\endcsname{1}
\expandafter\def\csname cvlo@g1.TPR_default|audioseal_base|clean|calibration\endcsname{100.0}
\expandafter\def\csname cvhi@g1.TPR_default|audioseal_base|clean|calibration\endcsname{100.0}
\expandafter\def\csname cvn@g1.TPR_default|audioseal_base|clean|calibration\endcsname{300}
\expandafter\def\csname cvd@g1.TPR_default|audioseal_base|clean|calibration\endcsname{300}
\expandafter\def\csname cv@g1.TPR_default|audioseal_streaming_a0.5|C0|appraisal\endcsname{1}
\expandafter\def\csname cvlo@g1.TPR_default|audioseal_streaming_a0.5|C0|appraisal\endcsname{100.0}
\expandafter\def\csname cvhi@g1.TPR_default|audioseal_streaming_a0.5|C0|appraisal\endcsname{100.0}
\expandafter\def\csname cvn@g1.TPR_default|audioseal_streaming_a0.5|C0|appraisal\endcsname{300}
\expandafter\def\csname cvd@g1.TPR_default|audioseal_streaming_a0.5|C0|appraisal\endcsname{300}
\expandafter\def\csname cv@g1.TPR_default|audioseal_streaming_a0.5|C0|calibration\endcsname{1}
\expandafter\def\csname cvlo@g1.TPR_default|audioseal_streaming_a0.5|C0|calibration\endcsname{100.0}
\expandafter\def\csname cvhi@g1.TPR_default|audioseal_streaming_a0.5|C0|calibration\endcsname{100.0}
\expandafter\def\csname cvn@g1.TPR_default|audioseal_streaming_a0.5|C0|calibration\endcsname{300}
\expandafter\def\csname cvd@g1.TPR_default|audioseal_streaming_a0.5|C0|calibration\endcsname{300}
\expandafter\def\csname cv@g1.TPR_default|audioseal_streaming_a0.5|P1+A|appraisal\endcsname{0}
\expandafter\def\csname cvlo@g1.TPR_default|audioseal_streaming_a0.5|P1+A|appraisal\endcsname{0.0}
\expandafter\def\csname cvhi@g1.TPR_default|audioseal_streaming_a0.5|P1+A|appraisal\endcsname{0.0}
\expandafter\def\csname cvn@g1.TPR_default|audioseal_streaming_a0.5|P1+A|appraisal\endcsname{0}
\expandafter\def\csname cvd@g1.TPR_default|audioseal_streaming_a0.5|P1+A|appraisal\endcsname{300}
\expandafter\def\csname cv@g1.TPR_default|audioseal_streaming_a0.5|P1+A|calibration\endcsname{0}
\expandafter\def\csname cvlo@g1.TPR_default|audioseal_streaming_a0.5|P1+A|calibration\endcsname{0.0}
\expandafter\def\csname cvhi@g1.TPR_default|audioseal_streaming_a0.5|P1+A|calibration\endcsname{0.0}
\expandafter\def\csname cvn@g1.TPR_default|audioseal_streaming_a0.5|P1+A|calibration\endcsname{0}
\expandafter\def\csname cvd@g1.TPR_default|audioseal_streaming_a0.5|P1+A|calibration\endcsname{300}
\expandafter\def\csname cv@g1.TPR_default|audioseal_streaming_a0.5|P1|appraisal\endcsname{0}
\expandafter\def\csname cvlo@g1.TPR_default|audioseal_streaming_a0.5|P1|appraisal\endcsname{0.0}
\expandafter\def\csname cvhi@g1.TPR_default|audioseal_streaming_a0.5|P1|appraisal\endcsname{0.0}
\expandafter\def\csname cvn@g1.TPR_default|audioseal_streaming_a0.5|P1|appraisal\endcsname{0}
\expandafter\def\csname cvd@g1.TPR_default|audioseal_streaming_a0.5|P1|appraisal\endcsname{300}
\expandafter\def\csname cv@g1.TPR_default|audioseal_streaming_a0.5|P1|calibration\endcsname{0}
\expandafter\def\csname cvlo@g1.TPR_default|audioseal_streaming_a0.5|P1|calibration\endcsname{0.0}
\expandafter\def\csname cvhi@g1.TPR_default|audioseal_streaming_a0.5|P1|calibration\endcsname{0.0}
\expandafter\def\csname cvn@g1.TPR_default|audioseal_streaming_a0.5|P1|calibration\endcsname{0}
\expandafter\def\csname cvd@g1.TPR_default|audioseal_streaming_a0.5|P1|calibration\endcsname{300}
\expandafter\def\csname cv@g1.TPR_default|audioseal_streaming_a0.5|P2+A|appraisal\endcsname{0}
\expandafter\def\csname cvlo@g1.TPR_default|audioseal_streaming_a0.5|P2+A|appraisal\endcsname{0.0}
\expandafter\def\csname cvhi@g1.TPR_default|audioseal_streaming_a0.5|P2+A|appraisal\endcsname{0.0}
\expandafter\def\csname cvn@g1.TPR_default|audioseal_streaming_a0.5|P2+A|appraisal\endcsname{0}
\expandafter\def\csname cvd@g1.TPR_default|audioseal_streaming_a0.5|P2+A|appraisal\endcsname{300}
\expandafter\def\csname cv@g1.TPR_default|audioseal_streaming_a0.5|P2+A|calibration\endcsname{0}
\expandafter\def\csname cvlo@g1.TPR_default|audioseal_streaming_a0.5|P2+A|calibration\endcsname{0.0}
\expandafter\def\csname cvhi@g1.TPR_default|audioseal_streaming_a0.5|P2+A|calibration\endcsname{0.0}
\expandafter\def\csname cvn@g1.TPR_default|audioseal_streaming_a0.5|P2+A|calibration\endcsname{0}
\expandafter\def\csname cvd@g1.TPR_default|audioseal_streaming_a0.5|P2+A|calibration\endcsname{300}
\expandafter\def\csname cv@g1.TPR_default|audioseal_streaming_a0.5|P2|appraisal\endcsname{0.07}
\expandafter\def\csname cvlo@g1.TPR_default|audioseal_streaming_a0.5|P2|appraisal\endcsname{3.7}
\expandafter\def\csname cvhi@g1.TPR_default|audioseal_streaming_a0.5|P2|appraisal\endcsname{10.8}
\expandafter\def\csname cvn@g1.TPR_default|audioseal_streaming_a0.5|P2|appraisal\endcsname{21}
\expandafter\def\csname cvd@g1.TPR_default|audioseal_streaming_a0.5|P2|appraisal\endcsname{300}
\expandafter\def\csname cv@g1.TPR_default|audioseal_streaming_a0.5|P2|calibration\endcsname{0.0867}
\expandafter\def\csname cvlo@g1.TPR_default|audioseal_streaming_a0.5|P2|calibration\endcsname{5.6}
\expandafter\def\csname cvhi@g1.TPR_default|audioseal_streaming_a0.5|P2|calibration\endcsname{12.0}
\expandafter\def\csname cvn@g1.TPR_default|audioseal_streaming_a0.5|P2|calibration\endcsname{26}
\expandafter\def\csname cvd@g1.TPR_default|audioseal_streaming_a0.5|P2|calibration\endcsname{300}
\expandafter\def\csname cv@g1.TPR_default|audioseal_streaming_a0.5|P3+A|appraisal\endcsname{0}
\expandafter\def\csname cvlo@g1.TPR_default|audioseal_streaming_a0.5|P3+A|appraisal\endcsname{0.0}
\expandafter\def\csname cvhi@g1.TPR_default|audioseal_streaming_a0.5|P3+A|appraisal\endcsname{0.0}
\expandafter\def\csname cvn@g1.TPR_default|audioseal_streaming_a0.5|P3+A|appraisal\endcsname{0}
\expandafter\def\csname cvd@g1.TPR_default|audioseal_streaming_a0.5|P3+A|appraisal\endcsname{300}
\expandafter\def\csname cv@g1.TPR_default|audioseal_streaming_a0.5|P3+A|calibration\endcsname{0}
\expandafter\def\csname cvlo@g1.TPR_default|audioseal_streaming_a0.5|P3+A|calibration\endcsname{0.0}
\expandafter\def\csname cvhi@g1.TPR_default|audioseal_streaming_a0.5|P3+A|calibration\endcsname{0.0}
\expandafter\def\csname cvn@g1.TPR_default|audioseal_streaming_a0.5|P3+A|calibration\endcsname{0}
\expandafter\def\csname cvd@g1.TPR_default|audioseal_streaming_a0.5|P3+A|calibration\endcsname{300}
\expandafter\def\csname cv@g1.TPR_default|audioseal_streaming_a0.5|P3|appraisal\endcsname{0}
\expandafter\def\csname cvlo@g1.TPR_default|audioseal_streaming_a0.5|P3|appraisal\endcsname{0.0}
\expandafter\def\csname cvhi@g1.TPR_default|audioseal_streaming_a0.5|P3|appraisal\endcsname{0.0}
\expandafter\def\csname cvn@g1.TPR_default|audioseal_streaming_a0.5|P3|appraisal\endcsname{0}
\expandafter\def\csname cvd@g1.TPR_default|audioseal_streaming_a0.5|P3|appraisal\endcsname{300}
\expandafter\def\csname cv@g1.TPR_default|audioseal_streaming_a0.5|P3|calibration\endcsname{0}
\expandafter\def\csname cvlo@g1.TPR_default|audioseal_streaming_a0.5|P3|calibration\endcsname{0.0}
\expandafter\def\csname cvhi@g1.TPR_default|audioseal_streaming_a0.5|P3|calibration\endcsname{0.0}
\expandafter\def\csname cvn@g1.TPR_default|audioseal_streaming_a0.5|P3|calibration\endcsname{0}
\expandafter\def\csname cvd@g1.TPR_default|audioseal_streaming_a0.5|P3|calibration\endcsname{300}
\expandafter\def\csname cv@g1.TPR_default|audioseal_streaming_a0.5|P4a+A|appraisal\endcsname{0}
\expandafter\def\csname cvlo@g1.TPR_default|audioseal_streaming_a0.5|P4a+A|appraisal\endcsname{0.0}
\expandafter\def\csname cvhi@g1.TPR_default|audioseal_streaming_a0.5|P4a+A|appraisal\endcsname{0.0}
\expandafter\def\csname cvn@g1.TPR_default|audioseal_streaming_a0.5|P4a+A|appraisal\endcsname{0}
\expandafter\def\csname cvd@g1.TPR_default|audioseal_streaming_a0.5|P4a+A|appraisal\endcsname{300}
\expandafter\def\csname cv@g1.TPR_default|audioseal_streaming_a0.5|P4a+A|calibration\endcsname{0}
\expandafter\def\csname cvlo@g1.TPR_default|audioseal_streaming_a0.5|P4a+A|calibration\endcsname{0.0}
\expandafter\def\csname cvhi@g1.TPR_default|audioseal_streaming_a0.5|P4a+A|calibration\endcsname{0.0}
\expandafter\def\csname cvn@g1.TPR_default|audioseal_streaming_a0.5|P4a+A|calibration\endcsname{0}
\expandafter\def\csname cvd@g1.TPR_default|audioseal_streaming_a0.5|P4a+A|calibration\endcsname{300}
\expandafter\def\csname cv@g1.TPR_default|audioseal_streaming_a0.5|P4a|appraisal\endcsname{0}
\expandafter\def\csname cvlo@g1.TPR_default|audioseal_streaming_a0.5|P4a|appraisal\endcsname{0.0}
\expandafter\def\csname cvhi@g1.TPR_default|audioseal_streaming_a0.5|P4a|appraisal\endcsname{0.0}
\expandafter\def\csname cvn@g1.TPR_default|audioseal_streaming_a0.5|P4a|appraisal\endcsname{0}
\expandafter\def\csname cvd@g1.TPR_default|audioseal_streaming_a0.5|P4a|appraisal\endcsname{300}
\expandafter\def\csname cv@g1.TPR_default|audioseal_streaming_a0.5|P4a|calibration\endcsname{0}
\expandafter\def\csname cvlo@g1.TPR_default|audioseal_streaming_a0.5|P4a|calibration\endcsname{0.0}
\expandafter\def\csname cvhi@g1.TPR_default|audioseal_streaming_a0.5|P4a|calibration\endcsname{0.0}
\expandafter\def\csname cvn@g1.TPR_default|audioseal_streaming_a0.5|P4a|calibration\endcsname{0}
\expandafter\def\csname cvd@g1.TPR_default|audioseal_streaming_a0.5|P4a|calibration\endcsname{300}
\expandafter\def\csname cv@g1.TPR_default|audioseal_streaming_a0.5|clean|appraisal\endcsname{1}
\expandafter\def\csname cvlo@g1.TPR_default|audioseal_streaming_a0.5|clean|appraisal\endcsname{100.0}
\expandafter\def\csname cvhi@g1.TPR_default|audioseal_streaming_a0.5|clean|appraisal\endcsname{100.0}
\expandafter\def\csname cvn@g1.TPR_default|audioseal_streaming_a0.5|clean|appraisal\endcsname{300}
\expandafter\def\csname cvd@g1.TPR_default|audioseal_streaming_a0.5|clean|appraisal\endcsname{300}
\expandafter\def\csname cv@g1.TPR_default|audioseal_streaming_a0.5|clean|calibration\endcsname{1}
\expandafter\def\csname cvlo@g1.TPR_default|audioseal_streaming_a0.5|clean|calibration\endcsname{100.0}
\expandafter\def\csname cvhi@g1.TPR_default|audioseal_streaming_a0.5|clean|calibration\endcsname{100.0}
\expandafter\def\csname cvn@g1.TPR_default|audioseal_streaming_a0.5|clean|calibration\endcsname{300}
\expandafter\def\csname cvd@g1.TPR_default|audioseal_streaming_a0.5|clean|calibration\endcsname{300}
\expandafter\def\csname cv@g1.TPR_default|audioseal_streaming|C0+A|appraisal\endcsname{0.477}
\expandafter\def\csname cvlo@g1.TPR_default|audioseal_streaming|C0+A|appraisal\endcsname{41.9}
\expandafter\def\csname cvhi@g1.TPR_default|audioseal_streaming|C0+A|appraisal\endcsname{53.7}
\expandafter\def\csname cvn@g1.TPR_default|audioseal_streaming|C0+A|appraisal\endcsname{143}
\expandafter\def\csname cvd@g1.TPR_default|audioseal_streaming|C0+A|appraisal\endcsname{300}
\expandafter\def\csname cv@g1.TPR_default|audioseal_streaming|C0+A|calibration\endcsname{0.46}
\expandafter\def\csname cvlo@g1.TPR_default|audioseal_streaming|C0+A|calibration\endcsname{38.9}
\expandafter\def\csname cvhi@g1.TPR_default|audioseal_streaming|C0+A|calibration\endcsname{52.5}
\expandafter\def\csname cvn@g1.TPR_default|audioseal_streaming|C0+A|calibration\endcsname{138}
\expandafter\def\csname cvd@g1.TPR_default|audioseal_streaming|C0+A|calibration\endcsname{300}
\expandafter\def\csname cv@g1.TPR_default|audioseal_streaming|C0|appraisal\endcsname{1}
\expandafter\def\csname cvlo@g1.TPR_default|audioseal_streaming|C0|appraisal\endcsname{100.0}
\expandafter\def\csname cvhi@g1.TPR_default|audioseal_streaming|C0|appraisal\endcsname{100.0}
\expandafter\def\csname cvn@g1.TPR_default|audioseal_streaming|C0|appraisal\endcsname{300}
\expandafter\def\csname cvd@g1.TPR_default|audioseal_streaming|C0|appraisal\endcsname{300}
\expandafter\def\csname cv@g1.TPR_default|audioseal_streaming|C0|calibration\endcsname{1}
\expandafter\def\csname cvlo@g1.TPR_default|audioseal_streaming|C0|calibration\endcsname{100.0}
\expandafter\def\csname cvhi@g1.TPR_default|audioseal_streaming|C0|calibration\endcsname{100.0}
\expandafter\def\csname cvn@g1.TPR_default|audioseal_streaming|C0|calibration\endcsname{300}
\expandafter\def\csname cvd@g1.TPR_default|audioseal_streaming|C0|calibration\endcsname{300}
\expandafter\def\csname cv@g1.TPR_default|audioseal_streaming|C1a|appraisal\endcsname{0}
\expandafter\def\csname cvlo@g1.TPR_default|audioseal_streaming|C1a|appraisal\endcsname{0.0}
\expandafter\def\csname cvhi@g1.TPR_default|audioseal_streaming|C1a|appraisal\endcsname{0.0}
\expandafter\def\csname cvn@g1.TPR_default|audioseal_streaming|C1a|appraisal\endcsname{0}
\expandafter\def\csname cvd@g1.TPR_default|audioseal_streaming|C1a|appraisal\endcsname{300}
\expandafter\def\csname cv@g1.TPR_default|audioseal_streaming|C1a|calibration\endcsname{0}
\expandafter\def\csname cvlo@g1.TPR_default|audioseal_streaming|C1a|calibration\endcsname{0.0}
\expandafter\def\csname cvhi@g1.TPR_default|audioseal_streaming|C1a|calibration\endcsname{0.0}
\expandafter\def\csname cvn@g1.TPR_default|audioseal_streaming|C1a|calibration\endcsname{0}
\expandafter\def\csname cvd@g1.TPR_default|audioseal_streaming|C1a|calibration\endcsname{300}
\expandafter\def\csname cv@g1.TPR_default|audioseal_streaming|C1b+A|appraisal\endcsname{0}
\expandafter\def\csname cvlo@g1.TPR_default|audioseal_streaming|C1b+A|appraisal\endcsname{0.0}
\expandafter\def\csname cvhi@g1.TPR_default|audioseal_streaming|C1b+A|appraisal\endcsname{0.0}
\expandafter\def\csname cvn@g1.TPR_default|audioseal_streaming|C1b+A|appraisal\endcsname{0}
\expandafter\def\csname cvd@g1.TPR_default|audioseal_streaming|C1b+A|appraisal\endcsname{300}
\expandafter\def\csname cv@g1.TPR_default|audioseal_streaming|C1b+A|calibration\endcsname{0}
\expandafter\def\csname cvlo@g1.TPR_default|audioseal_streaming|C1b+A|calibration\endcsname{0.0}
\expandafter\def\csname cvhi@g1.TPR_default|audioseal_streaming|C1b+A|calibration\endcsname{0.0}
\expandafter\def\csname cvn@g1.TPR_default|audioseal_streaming|C1b+A|calibration\endcsname{0}
\expandafter\def\csname cvd@g1.TPR_default|audioseal_streaming|C1b+A|calibration\endcsname{300}
\expandafter\def\csname cv@g1.TPR_default|audioseal_streaming|C1b|appraisal\endcsname{0}
\expandafter\def\csname cvlo@g1.TPR_default|audioseal_streaming|C1b|appraisal\endcsname{0.0}
\expandafter\def\csname cvhi@g1.TPR_default|audioseal_streaming|C1b|appraisal\endcsname{0.0}
\expandafter\def\csname cvn@g1.TPR_default|audioseal_streaming|C1b|appraisal\endcsname{0}
\expandafter\def\csname cvd@g1.TPR_default|audioseal_streaming|C1b|appraisal\endcsname{300}
\expandafter\def\csname cv@g1.TPR_default|audioseal_streaming|C1b|calibration\endcsname{0}
\expandafter\def\csname cvlo@g1.TPR_default|audioseal_streaming|C1b|calibration\endcsname{0.0}
\expandafter\def\csname cvhi@g1.TPR_default|audioseal_streaming|C1b|calibration\endcsname{0.0}
\expandafter\def\csname cvn@g1.TPR_default|audioseal_streaming|C1b|calibration\endcsname{0}
\expandafter\def\csname cvd@g1.TPR_default|audioseal_streaming|C1b|calibration\endcsname{300}
\expandafter\def\csname cv@g1.TPR_default|audioseal_streaming|O16|appraisal\endcsname{0}
\expandafter\def\csname cvlo@g1.TPR_default|audioseal_streaming|O16|appraisal\endcsname{0.0}
\expandafter\def\csname cvhi@g1.TPR_default|audioseal_streaming|O16|appraisal\endcsname{0.0}
\expandafter\def\csname cvn@g1.TPR_default|audioseal_streaming|O16|appraisal\endcsname{0}
\expandafter\def\csname cvd@g1.TPR_default|audioseal_streaming|O16|appraisal\endcsname{300}
\expandafter\def\csname cv@g1.TPR_default|audioseal_streaming|O16|calibration\endcsname{0.0033}
\expandafter\def\csname cvlo@g1.TPR_default|audioseal_streaming|O16|calibration\endcsname{0.0}
\expandafter\def\csname cvhi@g1.TPR_default|audioseal_streaming|O16|calibration\endcsname{1.0}
\expandafter\def\csname cvn@g1.TPR_default|audioseal_streaming|O16|calibration\endcsname{1}
\expandafter\def\csname cvd@g1.TPR_default|audioseal_streaming|O16|calibration\endcsname{300}
\expandafter\def\csname cv@g1.TPR_default|audioseal_streaming|P1+A|appraisal\endcsname{0}
\expandafter\def\csname cvlo@g1.TPR_default|audioseal_streaming|P1+A|appraisal\endcsname{0.0}
\expandafter\def\csname cvhi@g1.TPR_default|audioseal_streaming|P1+A|appraisal\endcsname{0.0}
\expandafter\def\csname cvn@g1.TPR_default|audioseal_streaming|P1+A|appraisal\endcsname{0}
\expandafter\def\csname cvd@g1.TPR_default|audioseal_streaming|P1+A|appraisal\endcsname{300}
\expandafter\def\csname cv@g1.TPR_default|audioseal_streaming|P1+A|calibration\endcsname{0}
\expandafter\def\csname cvlo@g1.TPR_default|audioseal_streaming|P1+A|calibration\endcsname{0.0}
\expandafter\def\csname cvhi@g1.TPR_default|audioseal_streaming|P1+A|calibration\endcsname{0.0}
\expandafter\def\csname cvn@g1.TPR_default|audioseal_streaming|P1+A|calibration\endcsname{0}
\expandafter\def\csname cvd@g1.TPR_default|audioseal_streaming|P1+A|calibration\endcsname{300}
\expandafter\def\csname cv@g1.TPR_default|audioseal_streaming|P1|appraisal\endcsname{0}
\expandafter\def\csname cvlo@g1.TPR_default|audioseal_streaming|P1|appraisal\endcsname{0.0}
\expandafter\def\csname cvhi@g1.TPR_default|audioseal_streaming|P1|appraisal\endcsname{0.0}
\expandafter\def\csname cvn@g1.TPR_default|audioseal_streaming|P1|appraisal\endcsname{0}
\expandafter\def\csname cvd@g1.TPR_default|audioseal_streaming|P1|appraisal\endcsname{300}
\expandafter\def\csname cv@g1.TPR_default|audioseal_streaming|P1|calibration\endcsname{0}
\expandafter\def\csname cvlo@g1.TPR_default|audioseal_streaming|P1|calibration\endcsname{0.0}
\expandafter\def\csname cvhi@g1.TPR_default|audioseal_streaming|P1|calibration\endcsname{0.0}
\expandafter\def\csname cvn@g1.TPR_default|audioseal_streaming|P1|calibration\endcsname{0}
\expandafter\def\csname cvd@g1.TPR_default|audioseal_streaming|P1|calibration\endcsname{300}
\expandafter\def\csname cv@g1.TPR_default|audioseal_streaming|P2+A|appraisal\endcsname{0}
\expandafter\def\csname cvlo@g1.TPR_default|audioseal_streaming|P2+A|appraisal\endcsname{0.0}
\expandafter\def\csname cvhi@g1.TPR_default|audioseal_streaming|P2+A|appraisal\endcsname{0.0}
\expandafter\def\csname cvn@g1.TPR_default|audioseal_streaming|P2+A|appraisal\endcsname{0}
\expandafter\def\csname cvd@g1.TPR_default|audioseal_streaming|P2+A|appraisal\endcsname{300}
\expandafter\def\csname cv@g1.TPR_default|audioseal_streaming|P2+A|calibration\endcsname{0}
\expandafter\def\csname cvlo@g1.TPR_default|audioseal_streaming|P2+A|calibration\endcsname{0.0}
\expandafter\def\csname cvhi@g1.TPR_default|audioseal_streaming|P2+A|calibration\endcsname{0.0}
\expandafter\def\csname cvn@g1.TPR_default|audioseal_streaming|P2+A|calibration\endcsname{0}
\expandafter\def\csname cvd@g1.TPR_default|audioseal_streaming|P2+A|calibration\endcsname{300}
\expandafter\def\csname cv@g1.TPR_default|audioseal_streaming|P2|appraisal\endcsname{0.93}
\expandafter\def\csname cvlo@g1.TPR_default|audioseal_streaming|P2|appraisal\endcsname{89.1}
\expandafter\def\csname cvhi@g1.TPR_default|audioseal_streaming|P2|appraisal\endcsname{96.7}
\expandafter\def\csname cvn@g1.TPR_default|audioseal_streaming|P2|appraisal\endcsname{279}
\expandafter\def\csname cvd@g1.TPR_default|audioseal_streaming|P2|appraisal\endcsname{300}
\expandafter\def\csname cv@g1.TPR_default|audioseal_streaming|P2|calibration\endcsname{0.943}
\expandafter\def\csname cvlo@g1.TPR_default|audioseal_streaming|P2|calibration\endcsname{91.1}
\expandafter\def\csname cvhi@g1.TPR_default|audioseal_streaming|P2|calibration\endcsname{97.0}
\expandafter\def\csname cvn@g1.TPR_default|audioseal_streaming|P2|calibration\endcsname{283}
\expandafter\def\csname cvd@g1.TPR_default|audioseal_streaming|P2|calibration\endcsname{300}
\expandafter\def\csname cv@g1.TPR_default|audioseal_streaming|P3+A|appraisal\endcsname{0}
\expandafter\def\csname cvlo@g1.TPR_default|audioseal_streaming|P3+A|appraisal\endcsname{0.0}
\expandafter\def\csname cvhi@g1.TPR_default|audioseal_streaming|P3+A|appraisal\endcsname{0.0}
\expandafter\def\csname cvn@g1.TPR_default|audioseal_streaming|P3+A|appraisal\endcsname{0}
\expandafter\def\csname cvd@g1.TPR_default|audioseal_streaming|P3+A|appraisal\endcsname{300}
\expandafter\def\csname cv@g1.TPR_default|audioseal_streaming|P3+A|calibration\endcsname{0}
\expandafter\def\csname cvlo@g1.TPR_default|audioseal_streaming|P3+A|calibration\endcsname{0.0}
\expandafter\def\csname cvhi@g1.TPR_default|audioseal_streaming|P3+A|calibration\endcsname{0.0}
\expandafter\def\csname cvn@g1.TPR_default|audioseal_streaming|P3+A|calibration\endcsname{0}
\expandafter\def\csname cvd@g1.TPR_default|audioseal_streaming|P3+A|calibration\endcsname{300}
\expandafter\def\csname cv@g1.TPR_default|audioseal_streaming|P3|appraisal\endcsname{0}
\expandafter\def\csname cvlo@g1.TPR_default|audioseal_streaming|P3|appraisal\endcsname{0.0}
\expandafter\def\csname cvhi@g1.TPR_default|audioseal_streaming|P3|appraisal\endcsname{0.0}
\expandafter\def\csname cvn@g1.TPR_default|audioseal_streaming|P3|appraisal\endcsname{0}
\expandafter\def\csname cvd@g1.TPR_default|audioseal_streaming|P3|appraisal\endcsname{300}
\expandafter\def\csname cv@g1.TPR_default|audioseal_streaming|P3|calibration\endcsname{0}
\expandafter\def\csname cvlo@g1.TPR_default|audioseal_streaming|P3|calibration\endcsname{0.0}
\expandafter\def\csname cvhi@g1.TPR_default|audioseal_streaming|P3|calibration\endcsname{0.0}
\expandafter\def\csname cvn@g1.TPR_default|audioseal_streaming|P3|calibration\endcsname{0}
\expandafter\def\csname cvd@g1.TPR_default|audioseal_streaming|P3|calibration\endcsname{300}
\expandafter\def\csname cv@g1.TPR_default|audioseal_streaming|P4a+A|appraisal\endcsname{0}
\expandafter\def\csname cvlo@g1.TPR_default|audioseal_streaming|P4a+A|appraisal\endcsname{0.0}
\expandafter\def\csname cvhi@g1.TPR_default|audioseal_streaming|P4a+A|appraisal\endcsname{0.0}
\expandafter\def\csname cvn@g1.TPR_default|audioseal_streaming|P4a+A|appraisal\endcsname{0}
\expandafter\def\csname cvd@g1.TPR_default|audioseal_streaming|P4a+A|appraisal\endcsname{300}
\expandafter\def\csname cv@g1.TPR_default|audioseal_streaming|P4a+A|calibration\endcsname{0}
\expandafter\def\csname cvlo@g1.TPR_default|audioseal_streaming|P4a+A|calibration\endcsname{0.0}
\expandafter\def\csname cvhi@g1.TPR_default|audioseal_streaming|P4a+A|calibration\endcsname{0.0}
\expandafter\def\csname cvn@g1.TPR_default|audioseal_streaming|P4a+A|calibration\endcsname{0}
\expandafter\def\csname cvd@g1.TPR_default|audioseal_streaming|P4a+A|calibration\endcsname{300}
\expandafter\def\csname cv@g1.TPR_default|audioseal_streaming|P4a|appraisal\endcsname{0}
\expandafter\def\csname cvlo@g1.TPR_default|audioseal_streaming|P4a|appraisal\endcsname{0.0}
\expandafter\def\csname cvhi@g1.TPR_default|audioseal_streaming|P4a|appraisal\endcsname{0.0}
\expandafter\def\csname cvn@g1.TPR_default|audioseal_streaming|P4a|appraisal\endcsname{0}
\expandafter\def\csname cvd@g1.TPR_default|audioseal_streaming|P4a|appraisal\endcsname{300}
\expandafter\def\csname cv@g1.TPR_default|audioseal_streaming|P4a|calibration\endcsname{0}
\expandafter\def\csname cvlo@g1.TPR_default|audioseal_streaming|P4a|calibration\endcsname{0.0}
\expandafter\def\csname cvhi@g1.TPR_default|audioseal_streaming|P4a|calibration\endcsname{0.0}
\expandafter\def\csname cvn@g1.TPR_default|audioseal_streaming|P4a|calibration\endcsname{0}
\expandafter\def\csname cvd@g1.TPR_default|audioseal_streaming|P4a|calibration\endcsname{300}
\expandafter\def\csname cv@g1.TPR_default|audioseal_streaming|P5|appraisal\endcsname{0}
\expandafter\def\csname cvlo@g1.TPR_default|audioseal_streaming|P5|appraisal\endcsname{0.0}
\expandafter\def\csname cvhi@g1.TPR_default|audioseal_streaming|P5|appraisal\endcsname{0.0}
\expandafter\def\csname cvn@g1.TPR_default|audioseal_streaming|P5|appraisal\endcsname{0}
\expandafter\def\csname cvd@g1.TPR_default|audioseal_streaming|P5|appraisal\endcsname{300}
\expandafter\def\csname cv@g1.TPR_default|audioseal_streaming|P5|calibration\endcsname{0}
\expandafter\def\csname cvlo@g1.TPR_default|audioseal_streaming|P5|calibration\endcsname{0.0}
\expandafter\def\csname cvhi@g1.TPR_default|audioseal_streaming|P5|calibration\endcsname{0.0}
\expandafter\def\csname cvn@g1.TPR_default|audioseal_streaming|P5|calibration\endcsname{0}
\expandafter\def\csname cvd@g1.TPR_default|audioseal_streaming|P5|calibration\endcsname{300}
\expandafter\def\csname cv@g1.TPR_default|audioseal_streaming|R-NT|appraisal\endcsname{0}
\expandafter\def\csname cvlo@g1.TPR_default|audioseal_streaming|R-NT|appraisal\endcsname{0.0}
\expandafter\def\csname cvhi@g1.TPR_default|audioseal_streaming|R-NT|appraisal\endcsname{0.0}
\expandafter\def\csname cvn@g1.TPR_default|audioseal_streaming|R-NT|appraisal\endcsname{0}
\expandafter\def\csname cvd@g1.TPR_default|audioseal_streaming|R-NT|appraisal\endcsname{300}
\expandafter\def\csname cv@g1.TPR_default|audioseal_streaming|R-NT|calibration\endcsname{0}
\expandafter\def\csname cvlo@g1.TPR_default|audioseal_streaming|R-NT|calibration\endcsname{0.0}
\expandafter\def\csname cvhi@g1.TPR_default|audioseal_streaming|R-NT|calibration\endcsname{0.0}
\expandafter\def\csname cvn@g1.TPR_default|audioseal_streaming|R-NT|calibration\endcsname{0}
\expandafter\def\csname cvd@g1.TPR_default|audioseal_streaming|R-NT|calibration\endcsname{300}
\expandafter\def\csname cv@g1.TPR_default|audioseal_streaming|clean|appraisal\endcsname{1}
\expandafter\def\csname cvlo@g1.TPR_default|audioseal_streaming|clean|appraisal\endcsname{100.0}
\expandafter\def\csname cvhi@g1.TPR_default|audioseal_streaming|clean|appraisal\endcsname{100.0}
\expandafter\def\csname cvn@g1.TPR_default|audioseal_streaming|clean|appraisal\endcsname{300}
\expandafter\def\csname cvd@g1.TPR_default|audioseal_streaming|clean|appraisal\endcsname{300}
\expandafter\def\csname cv@g1.TPR_default|audioseal_streaming|clean|calibration\endcsname{1}
\expandafter\def\csname cvlo@g1.TPR_default|audioseal_streaming|clean|calibration\endcsname{100.0}
\expandafter\def\csname cvhi@g1.TPR_default|audioseal_streaming|clean|calibration\endcsname{100.0}
\expandafter\def\csname cvn@g1.TPR_default|audioseal_streaming|clean|calibration\endcsname{300}
\expandafter\def\csname cvd@g1.TPR_default|audioseal_streaming|clean|calibration\endcsname{300}
\expandafter\def\csname cv@g1.TPR_default|aware_tol3|C0|appraisal\endcsname{1}
\expandafter\def\csname cvlo@g1.TPR_default|aware_tol3|C0|appraisal\endcsname{100.0}
\expandafter\def\csname cvhi@g1.TPR_default|aware_tol3|C0|appraisal\endcsname{100.0}
\expandafter\def\csname cvn@g1.TPR_default|aware_tol3|C0|appraisal\endcsname{300}
\expandafter\def\csname cvd@g1.TPR_default|aware_tol3|C0|appraisal\endcsname{300}
\expandafter\def\csname cv@g1.TPR_default|aware_tol3|C0|calibration\endcsname{1}
\expandafter\def\csname cvlo@g1.TPR_default|aware_tol3|C0|calibration\endcsname{100.0}
\expandafter\def\csname cvhi@g1.TPR_default|aware_tol3|C0|calibration\endcsname{100.0}
\expandafter\def\csname cvn@g1.TPR_default|aware_tol3|C0|calibration\endcsname{300}
\expandafter\def\csname cvd@g1.TPR_default|aware_tol3|C0|calibration\endcsname{300}
\expandafter\def\csname cv@g1.TPR_default|aware_tol3|P1+A|appraisal\endcsname{0.963}
\expandafter\def\csname cvlo@g1.TPR_default|aware_tol3|P1+A|appraisal\endcsname{94.0}
\expandafter\def\csname cvhi@g1.TPR_default|aware_tol3|P1+A|appraisal\endcsname{98.3}
\expandafter\def\csname cvn@g1.TPR_default|aware_tol3|P1+A|appraisal\endcsname{289}
\expandafter\def\csname cvd@g1.TPR_default|aware_tol3|P1+A|appraisal\endcsname{300}
\expandafter\def\csname cv@g1.TPR_default|aware_tol3|P1+A|calibration\endcsname{0.963}
\expandafter\def\csname cvlo@g1.TPR_default|aware_tol3|P1+A|calibration\endcsname{94.1}
\expandafter\def\csname cvhi@g1.TPR_default|aware_tol3|P1+A|calibration\endcsname{98.3}
\expandafter\def\csname cvn@g1.TPR_default|aware_tol3|P1+A|calibration\endcsname{289}
\expandafter\def\csname cvd@g1.TPR_default|aware_tol3|P1+A|calibration\endcsname{300}
\expandafter\def\csname cv@g1.TPR_default|aware_tol3|P1|appraisal\endcsname{0.96}
\expandafter\def\csname cvlo@g1.TPR_default|aware_tol3|P1|appraisal\endcsname{93.7}
\expandafter\def\csname cvhi@g1.TPR_default|aware_tol3|P1|appraisal\endcsname{98.0}
\expandafter\def\csname cvn@g1.TPR_default|aware_tol3|P1|appraisal\endcsname{288}
\expandafter\def\csname cvd@g1.TPR_default|aware_tol3|P1|appraisal\endcsname{300}
\expandafter\def\csname cv@g1.TPR_default|aware_tol3|P1|calibration\endcsname{0.957}
\expandafter\def\csname cvlo@g1.TPR_default|aware_tol3|P1|calibration\endcsname{93.3}
\expandafter\def\csname cvhi@g1.TPR_default|aware_tol3|P1|calibration\endcsname{98.0}
\expandafter\def\csname cvn@g1.TPR_default|aware_tol3|P1|calibration\endcsname{287}
\expandafter\def\csname cvd@g1.TPR_default|aware_tol3|P1|calibration\endcsname{300}
\expandafter\def\csname cv@g1.TPR_default|aware_tol3|P2+A|appraisal\endcsname{0.9}
\expandafter\def\csname cvlo@g1.TPR_default|aware_tol3|P2+A|appraisal\endcsname{86.0}
\expandafter\def\csname cvhi@g1.TPR_default|aware_tol3|P2+A|appraisal\endcsname{93.4}
\expandafter\def\csname cvn@g1.TPR_default|aware_tol3|P2+A|appraisal\endcsname{270}
\expandafter\def\csname cvd@g1.TPR_default|aware_tol3|P2+A|appraisal\endcsname{300}
\expandafter\def\csname cv@g1.TPR_default|aware_tol3|P2+A|calibration\endcsname{0.92}
\expandafter\def\csname cvlo@g1.TPR_default|aware_tol3|P2+A|calibration\endcsname{88.7}
\expandafter\def\csname cvhi@g1.TPR_default|aware_tol3|P2+A|calibration\endcsname{95.1}
\expandafter\def\csname cvn@g1.TPR_default|aware_tol3|P2+A|calibration\endcsname{276}
\expandafter\def\csname cvd@g1.TPR_default|aware_tol3|P2+A|calibration\endcsname{300}
\expandafter\def\csname cv@g1.TPR_default|aware_tol3|P2|appraisal\endcsname{0.923}
\expandafter\def\csname cvlo@g1.TPR_default|aware_tol3|P2|appraisal\endcsname{88.8}
\expandafter\def\csname cvhi@g1.TPR_default|aware_tol3|P2|appraisal\endcsname{95.4}
\expandafter\def\csname cvn@g1.TPR_default|aware_tol3|P2|appraisal\endcsname{277}
\expandafter\def\csname cvd@g1.TPR_default|aware_tol3|P2|appraisal\endcsname{300}
\expandafter\def\csname cv@g1.TPR_default|aware_tol3|P2|calibration\endcsname{0.933}
\expandafter\def\csname cvlo@g1.TPR_default|aware_tol3|P2|calibration\endcsname{90.3}
\expandafter\def\csname cvhi@g1.TPR_default|aware_tol3|P2|calibration\endcsname{96.0}
\expandafter\def\csname cvn@g1.TPR_default|aware_tol3|P2|calibration\endcsname{280}
\expandafter\def\csname cvd@g1.TPR_default|aware_tol3|P2|calibration\endcsname{300}
\expandafter\def\csname cv@g1.TPR_default|aware_tol3|P3+A|appraisal\endcsname{0.917}
\expandafter\def\csname cvlo@g1.TPR_default|aware_tol3|P3+A|appraisal\endcsname{88.1}
\expandafter\def\csname cvhi@g1.TPR_default|aware_tol3|P3+A|appraisal\endcsname{95.0}
\expandafter\def\csname cvn@g1.TPR_default|aware_tol3|P3+A|appraisal\endcsname{275}
\expandafter\def\csname cvd@g1.TPR_default|aware_tol3|P3+A|appraisal\endcsname{300}
\expandafter\def\csname cv@g1.TPR_default|aware_tol3|P3+A|calibration\endcsname{0.91}
\expandafter\def\csname cvlo@g1.TPR_default|aware_tol3|P3+A|calibration\endcsname{87.3}
\expandafter\def\csname cvhi@g1.TPR_default|aware_tol3|P3+A|calibration\endcsname{94.6}
\expandafter\def\csname cvn@g1.TPR_default|aware_tol3|P3+A|calibration\endcsname{273}
\expandafter\def\csname cvd@g1.TPR_default|aware_tol3|P3+A|calibration\endcsname{300}
\expandafter\def\csname cv@g1.TPR_default|aware_tol3|P3|appraisal\endcsname{0.917}
\expandafter\def\csname cvlo@g1.TPR_default|aware_tol3|P3|appraisal\endcsname{88.4}
\expandafter\def\csname cvhi@g1.TPR_default|aware_tol3|P3|appraisal\endcsname{94.4}
\expandafter\def\csname cvn@g1.TPR_default|aware_tol3|P3|appraisal\endcsname{275}
\expandafter\def\csname cvd@g1.TPR_default|aware_tol3|P3|appraisal\endcsname{300}
\expandafter\def\csname cv@g1.TPR_default|aware_tol3|P3|calibration\endcsname{0.883}
\expandafter\def\csname cvlo@g1.TPR_default|aware_tol3|P3|calibration\endcsname{84.0}
\expandafter\def\csname cvhi@g1.TPR_default|aware_tol3|P3|calibration\endcsname{92.3}
\expandafter\def\csname cvn@g1.TPR_default|aware_tol3|P3|calibration\endcsname{265}
\expandafter\def\csname cvd@g1.TPR_default|aware_tol3|P3|calibration\endcsname{300}
\expandafter\def\csname cv@g1.TPR_default|aware_tol3|P4a+A|appraisal\endcsname{0.433}
\expandafter\def\csname cvlo@g1.TPR_default|aware_tol3|P4a+A|appraisal\endcsname{36.6}
\expandafter\def\csname cvhi@g1.TPR_default|aware_tol3|P4a+A|appraisal\endcsname{50.5}
\expandafter\def\csname cvn@g1.TPR_default|aware_tol3|P4a+A|appraisal\endcsname{130}
\expandafter\def\csname cvd@g1.TPR_default|aware_tol3|P4a+A|appraisal\endcsname{300}
\expandafter\def\csname cv@g1.TPR_default|aware_tol3|P4a+A|calibration\endcsname{0.41}
\expandafter\def\csname cvlo@g1.TPR_default|aware_tol3|P4a+A|calibration\endcsname{34.5}
\expandafter\def\csname cvhi@g1.TPR_default|aware_tol3|P4a+A|calibration\endcsname{47.3}
\expandafter\def\csname cvn@g1.TPR_default|aware_tol3|P4a+A|calibration\endcsname{123}
\expandafter\def\csname cvd@g1.TPR_default|aware_tol3|P4a+A|calibration\endcsname{300}
\expandafter\def\csname cv@g1.TPR_default|aware_tol3|P4a|appraisal\endcsname{0.373}
\expandafter\def\csname cvlo@g1.TPR_default|aware_tol3|P4a|appraisal\endcsname{31.0}
\expandafter\def\csname cvhi@g1.TPR_default|aware_tol3|P4a|appraisal\endcsname{44.1}
\expandafter\def\csname cvn@g1.TPR_default|aware_tol3|P4a|appraisal\endcsname{112}
\expandafter\def\csname cvd@g1.TPR_default|aware_tol3|P4a|appraisal\endcsname{300}
\expandafter\def\csname cv@g1.TPR_default|aware_tol3|P4a|calibration\endcsname{0.36}
\expandafter\def\csname cvlo@g1.TPR_default|aware_tol3|P4a|calibration\endcsname{29.8}
\expandafter\def\csname cvhi@g1.TPR_default|aware_tol3|P4a|calibration\endcsname{42.2}
\expandafter\def\csname cvn@g1.TPR_default|aware_tol3|P4a|calibration\endcsname{108}
\expandafter\def\csname cvd@g1.TPR_default|aware_tol3|P4a|calibration\endcsname{300}
\expandafter\def\csname cv@g1.TPR_default|aware_tol3|clean|appraisal\endcsname{1}
\expandafter\def\csname cvlo@g1.TPR_default|aware_tol3|clean|appraisal\endcsname{100.0}
\expandafter\def\csname cvhi@g1.TPR_default|aware_tol3|clean|appraisal\endcsname{100.0}
\expandafter\def\csname cvn@g1.TPR_default|aware_tol3|clean|appraisal\endcsname{300}
\expandafter\def\csname cvd@g1.TPR_default|aware_tol3|clean|appraisal\endcsname{300}
\expandafter\def\csname cv@g1.TPR_default|aware_tol3|clean|calibration\endcsname{1}
\expandafter\def\csname cvlo@g1.TPR_default|aware_tol3|clean|calibration\endcsname{100.0}
\expandafter\def\csname cvhi@g1.TPR_default|aware_tol3|clean|calibration\endcsname{100.0}
\expandafter\def\csname cvn@g1.TPR_default|aware_tol3|clean|calibration\endcsname{300}
\expandafter\def\csname cvd@g1.TPR_default|aware_tol3|clean|calibration\endcsname{300}
\expandafter\def\csname cv@g1.TPR_default|aware_tol9|C0|appraisal\endcsname{1}
\expandafter\def\csname cvlo@g1.TPR_default|aware_tol9|C0|appraisal\endcsname{100.0}
\expandafter\def\csname cvhi@g1.TPR_default|aware_tol9|C0|appraisal\endcsname{100.0}
\expandafter\def\csname cvn@g1.TPR_default|aware_tol9|C0|appraisal\endcsname{300}
\expandafter\def\csname cvd@g1.TPR_default|aware_tol9|C0|appraisal\endcsname{300}
\expandafter\def\csname cv@g1.TPR_default|aware_tol9|C0|calibration\endcsname{1}
\expandafter\def\csname cvlo@g1.TPR_default|aware_tol9|C0|calibration\endcsname{100.0}
\expandafter\def\csname cvhi@g1.TPR_default|aware_tol9|C0|calibration\endcsname{100.0}
\expandafter\def\csname cvn@g1.TPR_default|aware_tol9|C0|calibration\endcsname{300}
\expandafter\def\csname cvd@g1.TPR_default|aware_tol9|C0|calibration\endcsname{300}
\expandafter\def\csname cv@g1.TPR_default|aware_tol9|P1+A|appraisal\endcsname{0.44}
\expandafter\def\csname cvlo@g1.TPR_default|aware_tol9|P1+A|appraisal\endcsname{37.5}
\expandafter\def\csname cvhi@g1.TPR_default|aware_tol9|P1+A|appraisal\endcsname{50.3}
\expandafter\def\csname cvn@g1.TPR_default|aware_tol9|P1+A|appraisal\endcsname{132}
\expandafter\def\csname cvd@g1.TPR_default|aware_tol9|P1+A|appraisal\endcsname{300}
\expandafter\def\csname cv@g1.TPR_default|aware_tol9|P1+A|calibration\endcsname{0.403}
\expandafter\def\csname cvlo@g1.TPR_default|aware_tol9|P1+A|calibration\endcsname{34.0}
\expandafter\def\csname cvhi@g1.TPR_default|aware_tol9|P1+A|calibration\endcsname{46.8}
\expandafter\def\csname cvn@g1.TPR_default|aware_tol9|P1+A|calibration\endcsname{121}
\expandafter\def\csname cvd@g1.TPR_default|aware_tol9|P1+A|calibration\endcsname{300}
\expandafter\def\csname cv@g1.TPR_default|aware_tol9|P1|appraisal\endcsname{0.393}
\expandafter\def\csname cvlo@g1.TPR_default|aware_tol9|P1|appraisal\endcsname{33.7}
\expandafter\def\csname cvhi@g1.TPR_default|aware_tol9|P1|appraisal\endcsname{45.2}
\expandafter\def\csname cvn@g1.TPR_default|aware_tol9|P1|appraisal\endcsname{118}
\expandafter\def\csname cvd@g1.TPR_default|aware_tol9|P1|appraisal\endcsname{300}
\expandafter\def\csname cv@g1.TPR_default|aware_tol9|P1|calibration\endcsname{0.38}
\expandafter\def\csname cvlo@g1.TPR_default|aware_tol9|P1|calibration\endcsname{32.2}
\expandafter\def\csname cvhi@g1.TPR_default|aware_tol9|P1|calibration\endcsname{43.9}
\expandafter\def\csname cvn@g1.TPR_default|aware_tol9|P1|calibration\endcsname{114}
\expandafter\def\csname cvd@g1.TPR_default|aware_tol9|P1|calibration\endcsname{300}
\expandafter\def\csname cv@g1.TPR_default|aware_tol9|P2+A|appraisal\endcsname{0.287}
\expandafter\def\csname cvlo@g1.TPR_default|aware_tol9|P2+A|appraisal\endcsname{22.6}
\expandafter\def\csname cvhi@g1.TPR_default|aware_tol9|P2+A|appraisal\endcsname{34.6}
\expandafter\def\csname cvn@g1.TPR_default|aware_tol9|P2+A|appraisal\endcsname{86}
\expandafter\def\csname cvd@g1.TPR_default|aware_tol9|P2+A|appraisal\endcsname{300}
\expandafter\def\csname cv@g1.TPR_default|aware_tol9|P2+A|calibration\endcsname{0.26}
\expandafter\def\csname cvlo@g1.TPR_default|aware_tol9|P2+A|calibration\endcsname{20.8}
\expandafter\def\csname cvhi@g1.TPR_default|aware_tol9|P2+A|calibration\endcsname{31.4}
\expandafter\def\csname cvn@g1.TPR_default|aware_tol9|P2+A|calibration\endcsname{78}
\expandafter\def\csname cvd@g1.TPR_default|aware_tol9|P2+A|calibration\endcsname{300}
\expandafter\def\csname cv@g1.TPR_default|aware_tol9|P2|appraisal\endcsname{0.38}
\expandafter\def\csname cvlo@g1.TPR_default|aware_tol9|P2|appraisal\endcsname{31.5}
\expandafter\def\csname cvhi@g1.TPR_default|aware_tol9|P2|appraisal\endcsname{44.5}
\expandafter\def\csname cvn@g1.TPR_default|aware_tol9|P2|appraisal\endcsname{114}
\expandafter\def\csname cvd@g1.TPR_default|aware_tol9|P2|appraisal\endcsname{300}
\expandafter\def\csname cv@g1.TPR_default|aware_tol9|P2|calibration\endcsname{0.347}
\expandafter\def\csname cvlo@g1.TPR_default|aware_tol9|P2|calibration\endcsname{29.0}
\expandafter\def\csname cvhi@g1.TPR_default|aware_tol9|P2|calibration\endcsname{40.4}
\expandafter\def\csname cvn@g1.TPR_default|aware_tol9|P2|calibration\endcsname{104}
\expandafter\def\csname cvd@g1.TPR_default|aware_tol9|P2|calibration\endcsname{300}
\expandafter\def\csname cv@g1.TPR_default|aware_tol9|P3+A|appraisal\endcsname{0.337}
\expandafter\def\csname cvlo@g1.TPR_default|aware_tol9|P3+A|appraisal\endcsname{27.3}
\expandafter\def\csname cvhi@g1.TPR_default|aware_tol9|P3+A|appraisal\endcsname{39.7}
\expandafter\def\csname cvn@g1.TPR_default|aware_tol9|P3+A|appraisal\endcsname{101}
\expandafter\def\csname cvd@g1.TPR_default|aware_tol9|P3+A|appraisal\endcsname{300}
\expandafter\def\csname cv@g1.TPR_default|aware_tol9|P3+A|calibration\endcsname{0.33}
\expandafter\def\csname cvlo@g1.TPR_default|aware_tol9|P3+A|calibration\endcsname{27.5}
\expandafter\def\csname cvhi@g1.TPR_default|aware_tol9|P3+A|calibration\endcsname{38.9}
\expandafter\def\csname cvn@g1.TPR_default|aware_tol9|P3+A|calibration\endcsname{99}
\expandafter\def\csname cvd@g1.TPR_default|aware_tol9|P3+A|calibration\endcsname{300}
\expandafter\def\csname cv@g1.TPR_default|aware_tol9|P3|appraisal\endcsname{0.35}
\expandafter\def\csname cvlo@g1.TPR_default|aware_tol9|P3|appraisal\endcsname{28.5}
\expandafter\def\csname cvhi@g1.TPR_default|aware_tol9|P3|appraisal\endcsname{41.1}
\expandafter\def\csname cvn@g1.TPR_default|aware_tol9|P3|appraisal\endcsname{105}
\expandafter\def\csname cvd@g1.TPR_default|aware_tol9|P3|appraisal\endcsname{300}
\expandafter\def\csname cv@g1.TPR_default|aware_tol9|P3|calibration\endcsname{0.307}
\expandafter\def\csname cvlo@g1.TPR_default|aware_tol9|P3|calibration\endcsname{25.3}
\expandafter\def\csname cvhi@g1.TPR_default|aware_tol9|P3|calibration\endcsname{36.1}
\expandafter\def\csname cvn@g1.TPR_default|aware_tol9|P3|calibration\endcsname{92}
\expandafter\def\csname cvd@g1.TPR_default|aware_tol9|P3|calibration\endcsname{300}
\expandafter\def\csname cv@g1.TPR_default|aware_tol9|P4a+A|appraisal\endcsname{0.0567}
\expandafter\def\csname cvlo@g1.TPR_default|aware_tol9|P4a+A|appraisal\endcsname{2.7}
\expandafter\def\csname cvhi@g1.TPR_default|aware_tol9|P4a+A|appraisal\endcsname{8.9}
\expandafter\def\csname cvn@g1.TPR_default|aware_tol9|P4a+A|appraisal\endcsname{17}
\expandafter\def\csname cvd@g1.TPR_default|aware_tol9|P4a+A|appraisal\endcsname{300}
\expandafter\def\csname cv@g1.TPR_default|aware_tol9|P4a+A|calibration\endcsname{0.04}
\expandafter\def\csname cvlo@g1.TPR_default|aware_tol9|P4a+A|calibration\endcsname{2.0}
\expandafter\def\csname cvhi@g1.TPR_default|aware_tol9|P4a+A|calibration\endcsname{6.0}
\expandafter\def\csname cvn@g1.TPR_default|aware_tol9|P4a+A|calibration\endcsname{12}
\expandafter\def\csname cvd@g1.TPR_default|aware_tol9|P4a+A|calibration\endcsname{300}
\expandafter\def\csname cv@g1.TPR_default|aware_tol9|P4a|appraisal\endcsname{0.04}
\expandafter\def\csname cvlo@g1.TPR_default|aware_tol9|P4a|appraisal\endcsname{2.0}
\expandafter\def\csname cvhi@g1.TPR_default|aware_tol9|P4a|appraisal\endcsname{6.2}
\expandafter\def\csname cvn@g1.TPR_default|aware_tol9|P4a|appraisal\endcsname{12}
\expandafter\def\csname cvd@g1.TPR_default|aware_tol9|P4a|appraisal\endcsname{300}
\expandafter\def\csname cv@g1.TPR_default|aware_tol9|P4a|calibration\endcsname{0.0467}
\expandafter\def\csname cvlo@g1.TPR_default|aware_tol9|P4a|calibration\endcsname{2.7}
\expandafter\def\csname cvhi@g1.TPR_default|aware_tol9|P4a|calibration\endcsname{6.9}
\expandafter\def\csname cvn@g1.TPR_default|aware_tol9|P4a|calibration\endcsname{14}
\expandafter\def\csname cvd@g1.TPR_default|aware_tol9|P4a|calibration\endcsname{300}
\expandafter\def\csname cv@g1.TPR_default|aware_tol9|clean|appraisal\endcsname{1}
\expandafter\def\csname cvlo@g1.TPR_default|aware_tol9|clean|appraisal\endcsname{100.0}
\expandafter\def\csname cvhi@g1.TPR_default|aware_tol9|clean|appraisal\endcsname{100.0}
\expandafter\def\csname cvn@g1.TPR_default|aware_tol9|clean|appraisal\endcsname{300}
\expandafter\def\csname cvd@g1.TPR_default|aware_tol9|clean|appraisal\endcsname{300}
\expandafter\def\csname cv@g1.TPR_default|aware_tol9|clean|calibration\endcsname{1}
\expandafter\def\csname cvlo@g1.TPR_default|aware_tol9|clean|calibration\endcsname{100.0}
\expandafter\def\csname cvhi@g1.TPR_default|aware_tol9|clean|calibration\endcsname{100.0}
\expandafter\def\csname cvn@g1.TPR_default|aware_tol9|clean|calibration\endcsname{300}
\expandafter\def\csname cvd@g1.TPR_default|aware_tol9|clean|calibration\endcsname{300}
\expandafter\def\csname cv@g1.TPR_default|aware|C0+A|appraisal\endcsname{1}
\expandafter\def\csname cvlo@g1.TPR_default|aware|C0+A|appraisal\endcsname{100.0}
\expandafter\def\csname cvhi@g1.TPR_default|aware|C0+A|appraisal\endcsname{100.0}
\expandafter\def\csname cvn@g1.TPR_default|aware|C0+A|appraisal\endcsname{300}
\expandafter\def\csname cvd@g1.TPR_default|aware|C0+A|appraisal\endcsname{300}
\expandafter\def\csname cv@g1.TPR_default|aware|C0+A|calibration\endcsname{1}
\expandafter\def\csname cvlo@g1.TPR_default|aware|C0+A|calibration\endcsname{100.0}
\expandafter\def\csname cvhi@g1.TPR_default|aware|C0+A|calibration\endcsname{100.0}
\expandafter\def\csname cvn@g1.TPR_default|aware|C0+A|calibration\endcsname{300}
\expandafter\def\csname cvd@g1.TPR_default|aware|C0+A|calibration\endcsname{300}
\expandafter\def\csname cv@g1.TPR_default|aware|C0|appraisal\endcsname{1}
\expandafter\def\csname cvlo@g1.TPR_default|aware|C0|appraisal\endcsname{100.0}
\expandafter\def\csname cvhi@g1.TPR_default|aware|C0|appraisal\endcsname{100.0}
\expandafter\def\csname cvn@g1.TPR_default|aware|C0|appraisal\endcsname{300}
\expandafter\def\csname cvd@g1.TPR_default|aware|C0|appraisal\endcsname{300}
\expandafter\def\csname cv@g1.TPR_default|aware|C0|calibration\endcsname{1}
\expandafter\def\csname cvlo@g1.TPR_default|aware|C0|calibration\endcsname{100.0}
\expandafter\def\csname cvhi@g1.TPR_default|aware|C0|calibration\endcsname{100.0}
\expandafter\def\csname cvn@g1.TPR_default|aware|C0|calibration\endcsname{300}
\expandafter\def\csname cvd@g1.TPR_default|aware|C0|calibration\endcsname{300}
\expandafter\def\csname cv@g1.TPR_default|aware|C1a|appraisal\endcsname{1}
\expandafter\def\csname cvlo@g1.TPR_default|aware|C1a|appraisal\endcsname{100.0}
\expandafter\def\csname cvhi@g1.TPR_default|aware|C1a|appraisal\endcsname{100.0}
\expandafter\def\csname cvn@g1.TPR_default|aware|C1a|appraisal\endcsname{300}
\expandafter\def\csname cvd@g1.TPR_default|aware|C1a|appraisal\endcsname{300}
\expandafter\def\csname cv@g1.TPR_default|aware|C1a|calibration\endcsname{1}
\expandafter\def\csname cvlo@g1.TPR_default|aware|C1a|calibration\endcsname{100.0}
\expandafter\def\csname cvhi@g1.TPR_default|aware|C1a|calibration\endcsname{100.0}
\expandafter\def\csname cvn@g1.TPR_default|aware|C1a|calibration\endcsname{300}
\expandafter\def\csname cvd@g1.TPR_default|aware|C1a|calibration\endcsname{300}
\expandafter\def\csname cv@g1.TPR_default|aware|C1b+A|appraisal\endcsname{1}
\expandafter\def\csname cvlo@g1.TPR_default|aware|C1b+A|appraisal\endcsname{100.0}
\expandafter\def\csname cvhi@g1.TPR_default|aware|C1b+A|appraisal\endcsname{100.0}
\expandafter\def\csname cvn@g1.TPR_default|aware|C1b+A|appraisal\endcsname{300}
\expandafter\def\csname cvd@g1.TPR_default|aware|C1b+A|appraisal\endcsname{300}
\expandafter\def\csname cv@g1.TPR_default|aware|C1b+A|calibration\endcsname{1}
\expandafter\def\csname cvlo@g1.TPR_default|aware|C1b+A|calibration\endcsname{100.0}
\expandafter\def\csname cvhi@g1.TPR_default|aware|C1b+A|calibration\endcsname{100.0}
\expandafter\def\csname cvn@g1.TPR_default|aware|C1b+A|calibration\endcsname{300}
\expandafter\def\csname cvd@g1.TPR_default|aware|C1b+A|calibration\endcsname{300}
\expandafter\def\csname cv@g1.TPR_default|aware|C1b|appraisal\endcsname{1}
\expandafter\def\csname cvlo@g1.TPR_default|aware|C1b|appraisal\endcsname{100.0}
\expandafter\def\csname cvhi@g1.TPR_default|aware|C1b|appraisal\endcsname{100.0}
\expandafter\def\csname cvn@g1.TPR_default|aware|C1b|appraisal\endcsname{300}
\expandafter\def\csname cvd@g1.TPR_default|aware|C1b|appraisal\endcsname{300}
\expandafter\def\csname cv@g1.TPR_default|aware|C1b|calibration\endcsname{1}
\expandafter\def\csname cvlo@g1.TPR_default|aware|C1b|calibration\endcsname{100.0}
\expandafter\def\csname cvhi@g1.TPR_default|aware|C1b|calibration\endcsname{100.0}
\expandafter\def\csname cvn@g1.TPR_default|aware|C1b|calibration\endcsname{300}
\expandafter\def\csname cvd@g1.TPR_default|aware|C1b|calibration\endcsname{300}
\expandafter\def\csname cv@g1.TPR_default|aware|O16|appraisal\endcsname{0.99}
\expandafter\def\csname cvlo@g1.TPR_default|aware|O16|appraisal\endcsname{97.7}
\expandafter\def\csname cvhi@g1.TPR_default|aware|O16|appraisal\endcsname{100.0}
\expandafter\def\csname cvn@g1.TPR_default|aware|O16|appraisal\endcsname{297}
\expandafter\def\csname cvd@g1.TPR_default|aware|O16|appraisal\endcsname{300}
\expandafter\def\csname cv@g1.TPR_default|aware|O16|calibration\endcsname{0.987}
\expandafter\def\csname cvlo@g1.TPR_default|aware|O16|calibration\endcsname{97.3}
\expandafter\def\csname cvhi@g1.TPR_default|aware|O16|calibration\endcsname{99.7}
\expandafter\def\csname cvn@g1.TPR_default|aware|O16|calibration\endcsname{296}
\expandafter\def\csname cvd@g1.TPR_default|aware|O16|calibration\endcsname{300}
\expandafter\def\csname cv@g1.TPR_default|aware|P1+A|appraisal\endcsname{0.863}
\expandafter\def\csname cvlo@g1.TPR_default|aware|P1+A|appraisal\endcsname{82.3}
\expandafter\def\csname cvhi@g1.TPR_default|aware|P1+A|appraisal\endcsname{90.6}
\expandafter\def\csname cvn@g1.TPR_default|aware|P1+A|appraisal\endcsname{259}
\expandafter\def\csname cvd@g1.TPR_default|aware|P1+A|appraisal\endcsname{300}
\expandafter\def\csname cv@g1.TPR_default|aware|P1+A|calibration\endcsname{0.847}
\expandafter\def\csname cvlo@g1.TPR_default|aware|P1+A|calibration\endcsname{80.5}
\expandafter\def\csname cvhi@g1.TPR_default|aware|P1+A|calibration\endcsname{88.5}
\expandafter\def\csname cvn@g1.TPR_default|aware|P1+A|calibration\endcsname{254}
\expandafter\def\csname cvd@g1.TPR_default|aware|P1+A|calibration\endcsname{300}
\expandafter\def\csname cv@g1.TPR_default|aware|P1|appraisal\endcsname{0.82}
\expandafter\def\csname cvlo@g1.TPR_default|aware|P1|appraisal\endcsname{77.7}
\expandafter\def\csname cvhi@g1.TPR_default|aware|P1|appraisal\endcsname{86.2}
\expandafter\def\csname cvn@g1.TPR_default|aware|P1|appraisal\endcsname{246}
\expandafter\def\csname cvd@g1.TPR_default|aware|P1|appraisal\endcsname{300}
\expandafter\def\csname cv@g1.TPR_default|aware|P1|calibration\endcsname{0.837}
\expandafter\def\csname cvlo@g1.TPR_default|aware|P1|calibration\endcsname{79.1}
\expandafter\def\csname cvhi@g1.TPR_default|aware|P1|calibration\endcsname{88.0}
\expandafter\def\csname cvn@g1.TPR_default|aware|P1|calibration\endcsname{251}
\expandafter\def\csname cvd@g1.TPR_default|aware|P1|calibration\endcsname{300}
\expandafter\def\csname cv@g1.TPR_default|aware|P2+A|appraisal\endcsname{0.7}
\expandafter\def\csname cvlo@g1.TPR_default|aware|P2+A|appraisal\endcsname{64.0}
\expandafter\def\csname cvhi@g1.TPR_default|aware|P2+A|appraisal\endcsname{75.8}
\expandafter\def\csname cvn@g1.TPR_default|aware|P2+A|appraisal\endcsname{210}
\expandafter\def\csname cvd@g1.TPR_default|aware|P2+A|appraisal\endcsname{300}
\expandafter\def\csname cv@g1.TPR_default|aware|P2+A|calibration\endcsname{0.657}
\expandafter\def\csname cvlo@g1.TPR_default|aware|P2+A|calibration\endcsname{60.6}
\expandafter\def\csname cvhi@g1.TPR_default|aware|P2+A|calibration\endcsname{70.8}
\expandafter\def\csname cvn@g1.TPR_default|aware|P2+A|calibration\endcsname{197}
\expandafter\def\csname cvd@g1.TPR_default|aware|P2+A|calibration\endcsname{300}
\expandafter\def\csname cv@g1.TPR_default|aware|P2|appraisal\endcsname{0.8}
\expandafter\def\csname cvlo@g1.TPR_default|aware|P2|appraisal\endcsname{74.9}
\expandafter\def\csname cvhi@g1.TPR_default|aware|P2|appraisal\endcsname{85.2}
\expandafter\def\csname cvn@g1.TPR_default|aware|P2|appraisal\endcsname{240}
\expandafter\def\csname cvd@g1.TPR_default|aware|P2|appraisal\endcsname{300}
\expandafter\def\csname cv@g1.TPR_default|aware|P2|calibration\endcsname{0.74}
\expandafter\def\csname cvlo@g1.TPR_default|aware|P2|calibration\endcsname{69.2}
\expandafter\def\csname cvhi@g1.TPR_default|aware|P2|calibration\endcsname{78.9}
\expandafter\def\csname cvn@g1.TPR_default|aware|P2|calibration\endcsname{222}
\expandafter\def\csname cvd@g1.TPR_default|aware|P2|calibration\endcsname{300}
\expandafter\def\csname cv@g1.TPR_default|aware|P3+A|appraisal\endcsname{0.75}
\expandafter\def\csname cvlo@g1.TPR_default|aware|P3+A|appraisal\endcsname{68.8}
\expandafter\def\csname cvhi@g1.TPR_default|aware|P3+A|appraisal\endcsname{80.5}
\expandafter\def\csname cvn@g1.TPR_default|aware|P3+A|appraisal\endcsname{225}
\expandafter\def\csname cvd@g1.TPR_default|aware|P3+A|appraisal\endcsname{300}
\expandafter\def\csname cv@g1.TPR_default|aware|P3+A|calibration\endcsname{0.713}
\expandafter\def\csname cvlo@g1.TPR_default|aware|P3+A|calibration\endcsname{65.6}
\expandafter\def\csname cvhi@g1.TPR_default|aware|P3+A|calibration\endcsname{76.9}
\expandafter\def\csname cvn@g1.TPR_default|aware|P3+A|calibration\endcsname{214}
\expandafter\def\csname cvd@g1.TPR_default|aware|P3+A|calibration\endcsname{300}
\expandafter\def\csname cv@g1.TPR_default|aware|P3|appraisal\endcsname{0.75}
\expandafter\def\csname cvlo@g1.TPR_default|aware|P3|appraisal\endcsname{69.1}
\expandafter\def\csname cvhi@g1.TPR_default|aware|P3|appraisal\endcsname{80.3}
\expandafter\def\csname cvn@g1.TPR_default|aware|P3|appraisal\endcsname{225}
\expandafter\def\csname cvd@g1.TPR_default|aware|P3|appraisal\endcsname{300}
\expandafter\def\csname cv@g1.TPR_default|aware|P3|calibration\endcsname{0.707}
\expandafter\def\csname cvlo@g1.TPR_default|aware|P3|calibration\endcsname{65.0}
\expandafter\def\csname cvhi@g1.TPR_default|aware|P3|calibration\endcsname{76.5}
\expandafter\def\csname cvn@g1.TPR_default|aware|P3|calibration\endcsname{212}
\expandafter\def\csname cvd@g1.TPR_default|aware|P3|calibration\endcsname{300}
\expandafter\def\csname cv@g1.TPR_default|aware|P4a+A|appraisal\endcsname{0.24}
\expandafter\def\csname cvlo@g1.TPR_default|aware|P4a+A|appraisal\endcsname{18.1}
\expandafter\def\csname cvhi@g1.TPR_default|aware|P4a+A|appraisal\endcsname{29.9}
\expandafter\def\csname cvn@g1.TPR_default|aware|P4a+A|appraisal\endcsname{72}
\expandafter\def\csname cvd@g1.TPR_default|aware|P4a+A|appraisal\endcsname{300}
\expandafter\def\csname cv@g1.TPR_default|aware|P4a+A|calibration\endcsname{0.177}
\expandafter\def\csname cvlo@g1.TPR_default|aware|P4a+A|calibration\endcsname{13.4}
\expandafter\def\csname cvhi@g1.TPR_default|aware|P4a+A|calibration\endcsname{22.3}
\expandafter\def\csname cvn@g1.TPR_default|aware|P4a+A|calibration\endcsname{53}
\expandafter\def\csname cvd@g1.TPR_default|aware|P4a+A|calibration\endcsname{300}
\expandafter\def\csname cv@g1.TPR_default|aware|P4a|appraisal\endcsname{0.2}
\expandafter\def\csname cvlo@g1.TPR_default|aware|P4a|appraisal\endcsname{14.3}
\expandafter\def\csname cvhi@g1.TPR_default|aware|P4a|appraisal\endcsname{25.7}
\expandafter\def\csname cvn@g1.TPR_default|aware|P4a|appraisal\endcsname{60}
\expandafter\def\csname cvd@g1.TPR_default|aware|P4a|appraisal\endcsname{300}
\expandafter\def\csname cv@g1.TPR_default|aware|P4a|calibration\endcsname{0.16}
\expandafter\def\csname cvlo@g1.TPR_default|aware|P4a|calibration\endcsname{11.7}
\expandafter\def\csname cvhi@g1.TPR_default|aware|P4a|calibration\endcsname{20.8}
\expandafter\def\csname cvn@g1.TPR_default|aware|P4a|calibration\endcsname{48}
\expandafter\def\csname cvd@g1.TPR_default|aware|P4a|calibration\endcsname{300}
\expandafter\def\csname cv@g1.TPR_default|aware|P5|appraisal\endcsname{0.67}
\expandafter\def\csname cvlo@g1.TPR_default|aware|P5|appraisal\endcsname{61.7}
\expandafter\def\csname cvhi@g1.TPR_default|aware|P5|appraisal\endcsname{72.2}
\expandafter\def\csname cvn@g1.TPR_default|aware|P5|appraisal\endcsname{201}
\expandafter\def\csname cvd@g1.TPR_default|aware|P5|appraisal\endcsname{300}
\expandafter\def\csname cv@g1.TPR_default|aware|P5|calibration\endcsname{0.653}
\expandafter\def\csname cvlo@g1.TPR_default|aware|P5|calibration\endcsname{60.2}
\expandafter\def\csname cvhi@g1.TPR_default|aware|P5|calibration\endcsname{70.5}
\expandafter\def\csname cvn@g1.TPR_default|aware|P5|calibration\endcsname{196}
\expandafter\def\csname cvd@g1.TPR_default|aware|P5|calibration\endcsname{300}
\expandafter\def\csname cv@g1.TPR_default|aware|R-NT|appraisal\endcsname{0.973}
\expandafter\def\csname cvlo@g1.TPR_default|aware|R-NT|appraisal\endcsname{95.6}
\expandafter\def\csname cvhi@g1.TPR_default|aware|R-NT|appraisal\endcsname{99.0}
\expandafter\def\csname cvn@g1.TPR_default|aware|R-NT|appraisal\endcsname{292}
\expandafter\def\csname cvd@g1.TPR_default|aware|R-NT|appraisal\endcsname{300}
\expandafter\def\csname cv@g1.TPR_default|aware|R-NT|calibration\endcsname{0.963}
\expandafter\def\csname cvlo@g1.TPR_default|aware|R-NT|calibration\endcsname{93.4}
\expandafter\def\csname cvhi@g1.TPR_default|aware|R-NT|calibration\endcsname{98.7}
\expandafter\def\csname cvn@g1.TPR_default|aware|R-NT|calibration\endcsname{289}
\expandafter\def\csname cvd@g1.TPR_default|aware|R-NT|calibration\endcsname{300}
\expandafter\def\csname cv@g1.TPR_default|aware|clean|appraisal\endcsname{1}
\expandafter\def\csname cvlo@g1.TPR_default|aware|clean|appraisal\endcsname{100.0}
\expandafter\def\csname cvhi@g1.TPR_default|aware|clean|appraisal\endcsname{100.0}
\expandafter\def\csname cvn@g1.TPR_default|aware|clean|appraisal\endcsname{300}
\expandafter\def\csname cvd@g1.TPR_default|aware|clean|appraisal\endcsname{300}
\expandafter\def\csname cv@g1.TPR_default|aware|clean|calibration\endcsname{1}
\expandafter\def\csname cvlo@g1.TPR_default|aware|clean|calibration\endcsname{100.0}
\expandafter\def\csname cvhi@g1.TPR_default|aware|clean|calibration\endcsname{100.0}
\expandafter\def\csname cvn@g1.TPR_default|aware|clean|calibration\endcsname{300}
\expandafter\def\csname cvd@g1.TPR_default|aware|clean|calibration\endcsname{300}
\expandafter\def\csname cv@g1.TPR_default|cb_default|C0|appraisal\endcsname{1}
\expandafter\def\csname cvlo@g1.TPR_default|cb_default|C0|appraisal\endcsname{100.0}
\expandafter\def\csname cvhi@g1.TPR_default|cb_default|C0|appraisal\endcsname{100.0}
\expandafter\def\csname cvn@g1.TPR_default|cb_default|C0|appraisal\endcsname{300}
\expandafter\def\csname cvd@g1.TPR_default|cb_default|C0|appraisal\endcsname{300}
\expandafter\def\csname cv@g1.TPR_default|cb_default|P1+A|appraisal\endcsname{0.907}
\expandafter\def\csname cvlo@g1.TPR_default|cb_default|P1+A|appraisal\endcsname{85.9}
\expandafter\def\csname cvhi@g1.TPR_default|cb_default|P1+A|appraisal\endcsname{94.8}
\expandafter\def\csname cvn@g1.TPR_default|cb_default|P1+A|appraisal\endcsname{272}
\expandafter\def\csname cvd@g1.TPR_default|cb_default|P1+A|appraisal\endcsname{300}
\expandafter\def\csname cv@g1.TPR_default|cb_default|P1|appraisal\endcsname{0.97}
\expandafter\def\csname cvlo@g1.TPR_default|cb_default|P1|appraisal\endcsname{94.6}
\expandafter\def\csname cvhi@g1.TPR_default|cb_default|P1|appraisal\endcsname{99.0}
\expandafter\def\csname cvn@g1.TPR_default|cb_default|P1|appraisal\endcsname{291}
\expandafter\def\csname cvd@g1.TPR_default|cb_default|P1|appraisal\endcsname{300}
\expandafter\def\csname cv@g1.TPR_default|cb_default|P2+A|appraisal\endcsname{0.763}
\expandafter\def\csname cvlo@g1.TPR_default|cb_default|P2+A|appraisal\endcsname{69.2}
\expandafter\def\csname cvhi@g1.TPR_default|cb_default|P2+A|appraisal\endcsname{82.8}
\expandafter\def\csname cvn@g1.TPR_default|cb_default|P2+A|appraisal\endcsname{229}
\expandafter\def\csname cvd@g1.TPR_default|cb_default|P2+A|appraisal\endcsname{300}
\expandafter\def\csname cv@g1.TPR_default|cb_default|P2|appraisal\endcsname{0.887}
\expandafter\def\csname cvlo@g1.TPR_default|cb_default|P2|appraisal\endcsname{83.6}
\expandafter\def\csname cvhi@g1.TPR_default|cb_default|P2|appraisal\endcsname{93.1}
\expandafter\def\csname cvn@g1.TPR_default|cb_default|P2|appraisal\endcsname{266}
\expandafter\def\csname cvd@g1.TPR_default|cb_default|P2|appraisal\endcsname{300}
\expandafter\def\csname cv@g1.TPR_default|cb_default|P3+A|appraisal\endcsname{0.557}
\expandafter\def\csname cvlo@g1.TPR_default|cb_default|P3+A|appraisal\endcsname{47.4}
\expandafter\def\csname cvhi@g1.TPR_default|cb_default|P3+A|appraisal\endcsname{63.8}
\expandafter\def\csname cvn@g1.TPR_default|cb_default|P3+A|appraisal\endcsname{167}
\expandafter\def\csname cvd@g1.TPR_default|cb_default|P3+A|appraisal\endcsname{300}
\expandafter\def\csname cv@g1.TPR_default|cb_default|P3|appraisal\endcsname{0.82}
\expandafter\def\csname cvlo@g1.TPR_default|cb_default|P3|appraisal\endcsname{75.4}
\expandafter\def\csname cvhi@g1.TPR_default|cb_default|P3|appraisal\endcsname{87.6}
\expandafter\def\csname cvn@g1.TPR_default|cb_default|P3|appraisal\endcsname{246}
\expandafter\def\csname cvd@g1.TPR_default|cb_default|P3|appraisal\endcsname{300}
\expandafter\def\csname cv@g1.TPR_default|cb_default|P4a+A|appraisal\endcsname{0.103}
\expandafter\def\csname cvlo@g1.TPR_default|cb_default|P4a+A|appraisal\endcsname{6.3}
\expandafter\def\csname cvhi@g1.TPR_default|cb_default|P4a+A|appraisal\endcsname{14.7}
\expandafter\def\csname cvn@g1.TPR_default|cb_default|P4a+A|appraisal\endcsname{31}
\expandafter\def\csname cvd@g1.TPR_default|cb_default|P4a+A|appraisal\endcsname{300}
\expandafter\def\csname cv@g1.TPR_default|cb_default|P4a|appraisal\endcsname{0.297}
\expandafter\def\csname cvlo@g1.TPR_default|cb_default|P4a|appraisal\endcsname{22.4}
\expandafter\def\csname cvhi@g1.TPR_default|cb_default|P4a|appraisal\endcsname{36.9}
\expandafter\def\csname cvn@g1.TPR_default|cb_default|P4a|appraisal\endcsname{89}
\expandafter\def\csname cvd@g1.TPR_default|cb_default|P4a|appraisal\endcsname{300}
\expandafter\def\csname cv@g1.TPR_default|cb_default|clean|appraisal\endcsname{1}
\expandafter\def\csname cvlo@g1.TPR_default|cb_default|clean|appraisal\endcsname{100.0}
\expandafter\def\csname cvhi@g1.TPR_default|cb_default|clean|appraisal\endcsname{100.0}
\expandafter\def\csname cvn@g1.TPR_default|cb_default|clean|appraisal\endcsname{300}
\expandafter\def\csname cvd@g1.TPR_default|cb_default|clean|appraisal\endcsname{300}
\expandafter\def\csname cv@g1.TPR_default|cb_pre|C0|appraisal\endcsname{0.0067}
\expandafter\def\csname cvlo@g1.TPR_default|cb_pre|C0|appraisal\endcsname{0.0}
\expandafter\def\csname cvhi@g1.TPR_default|cb_pre|C0|appraisal\endcsname{2.0}
\expandafter\def\csname cvn@g1.TPR_default|cb_pre|C0|appraisal\endcsname{2}
\expandafter\def\csname cvd@g1.TPR_default|cb_pre|C0|appraisal\endcsname{300}
\expandafter\def\csname cv@g1.TPR_default|cb_pre|P1+A|appraisal\endcsname{0}
\expandafter\def\csname cvlo@g1.TPR_default|cb_pre|P1+A|appraisal\endcsname{0.0}
\expandafter\def\csname cvhi@g1.TPR_default|cb_pre|P1+A|appraisal\endcsname{0.0}
\expandafter\def\csname cvn@g1.TPR_default|cb_pre|P1+A|appraisal\endcsname{0}
\expandafter\def\csname cvd@g1.TPR_default|cb_pre|P1+A|appraisal\endcsname{300}
\expandafter\def\csname cv@g1.TPR_default|cb_pre|P1|appraisal\endcsname{0}
\expandafter\def\csname cvlo@g1.TPR_default|cb_pre|P1|appraisal\endcsname{0.0}
\expandafter\def\csname cvhi@g1.TPR_default|cb_pre|P1|appraisal\endcsname{0.0}
\expandafter\def\csname cvn@g1.TPR_default|cb_pre|P1|appraisal\endcsname{0}
\expandafter\def\csname cvd@g1.TPR_default|cb_pre|P1|appraisal\endcsname{300}
\expandafter\def\csname cv@g1.TPR_default|cb_pre|P2+A|appraisal\endcsname{0}
\expandafter\def\csname cvlo@g1.TPR_default|cb_pre|P2+A|appraisal\endcsname{0.0}
\expandafter\def\csname cvhi@g1.TPR_default|cb_pre|P2+A|appraisal\endcsname{0.0}
\expandafter\def\csname cvn@g1.TPR_default|cb_pre|P2+A|appraisal\endcsname{0}
\expandafter\def\csname cvd@g1.TPR_default|cb_pre|P2+A|appraisal\endcsname{300}
\expandafter\def\csname cv@g1.TPR_default|cb_pre|P2|appraisal\endcsname{0}
\expandafter\def\csname cvlo@g1.TPR_default|cb_pre|P2|appraisal\endcsname{0.0}
\expandafter\def\csname cvhi@g1.TPR_default|cb_pre|P2|appraisal\endcsname{0.0}
\expandafter\def\csname cvn@g1.TPR_default|cb_pre|P2|appraisal\endcsname{0}
\expandafter\def\csname cvd@g1.TPR_default|cb_pre|P2|appraisal\endcsname{300}
\expandafter\def\csname cv@g1.TPR_default|cb_pre|P3+A|appraisal\endcsname{0}
\expandafter\def\csname cvlo@g1.TPR_default|cb_pre|P3+A|appraisal\endcsname{0.0}
\expandafter\def\csname cvhi@g1.TPR_default|cb_pre|P3+A|appraisal\endcsname{0.0}
\expandafter\def\csname cvn@g1.TPR_default|cb_pre|P3+A|appraisal\endcsname{0}
\expandafter\def\csname cvd@g1.TPR_default|cb_pre|P3+A|appraisal\endcsname{300}
\expandafter\def\csname cv@g1.TPR_default|cb_pre|P3|appraisal\endcsname{0}
\expandafter\def\csname cvlo@g1.TPR_default|cb_pre|P3|appraisal\endcsname{0.0}
\expandafter\def\csname cvhi@g1.TPR_default|cb_pre|P3|appraisal\endcsname{0.0}
\expandafter\def\csname cvn@g1.TPR_default|cb_pre|P3|appraisal\endcsname{0}
\expandafter\def\csname cvd@g1.TPR_default|cb_pre|P3|appraisal\endcsname{300}
\expandafter\def\csname cv@g1.TPR_default|cb_pre|P4a+A|appraisal\endcsname{0}
\expandafter\def\csname cvlo@g1.TPR_default|cb_pre|P4a+A|appraisal\endcsname{0.0}
\expandafter\def\csname cvhi@g1.TPR_default|cb_pre|P4a+A|appraisal\endcsname{0.0}
\expandafter\def\csname cvn@g1.TPR_default|cb_pre|P4a+A|appraisal\endcsname{0}
\expandafter\def\csname cvd@g1.TPR_default|cb_pre|P4a+A|appraisal\endcsname{300}
\expandafter\def\csname cv@g1.TPR_default|cb_pre|P4a|appraisal\endcsname{0}
\expandafter\def\csname cvlo@g1.TPR_default|cb_pre|P4a|appraisal\endcsname{0.0}
\expandafter\def\csname cvhi@g1.TPR_default|cb_pre|P4a|appraisal\endcsname{0.0}
\expandafter\def\csname cvn@g1.TPR_default|cb_pre|P4a|appraisal\endcsname{0}
\expandafter\def\csname cvd@g1.TPR_default|cb_pre|P4a|appraisal\endcsname{300}
\expandafter\def\csname cv@g1.TPR_default|cb_pre|clean|appraisal\endcsname{0.0067}
\expandafter\def\csname cvlo@g1.TPR_default|cb_pre|clean|appraisal\endcsname{0.0}
\expandafter\def\csname cvhi@g1.TPR_default|cb_pre|clean|appraisal\endcsname{2.0}
\expandafter\def\csname cvn@g1.TPR_default|cb_pre|clean|appraisal\endcsname{2}
\expandafter\def\csname cvd@g1.TPR_default|cb_pre|clean|appraisal\endcsname{300}
\expandafter\def\csname cv@g1.TPR_default|craw_tp30|C0|appraisal\endcsname{1}
\expandafter\def\csname cvlo@g1.TPR_default|craw_tp30|C0|appraisal\endcsname{100.0}
\expandafter\def\csname cvhi@g1.TPR_default|craw_tp30|C0|appraisal\endcsname{100.0}
\expandafter\def\csname cvn@g1.TPR_default|craw_tp30|C0|appraisal\endcsname{300}
\expandafter\def\csname cvd@g1.TPR_default|craw_tp30|C0|appraisal\endcsname{300}
\expandafter\def\csname cv@g1.TPR_default|craw_tp30|C0|calibration\endcsname{1}
\expandafter\def\csname cvlo@g1.TPR_default|craw_tp30|C0|calibration\endcsname{100.0}
\expandafter\def\csname cvhi@g1.TPR_default|craw_tp30|C0|calibration\endcsname{100.0}
\expandafter\def\csname cvn@g1.TPR_default|craw_tp30|C0|calibration\endcsname{300}
\expandafter\def\csname cvd@g1.TPR_default|craw_tp30|C0|calibration\endcsname{300}
\expandafter\def\csname cv@g1.TPR_default|craw_tp30|P1+A|appraisal\endcsname{0.963}
\expandafter\def\csname cvlo@g1.TPR_default|craw_tp30|P1+A|appraisal\endcsname{94.0}
\expandafter\def\csname cvhi@g1.TPR_default|craw_tp30|P1+A|appraisal\endcsname{98.3}
\expandafter\def\csname cvn@g1.TPR_default|craw_tp30|P1+A|appraisal\endcsname{289}
\expandafter\def\csname cvd@g1.TPR_default|craw_tp30|P1+A|appraisal\endcsname{300}
\expandafter\def\csname cv@g1.TPR_default|craw_tp30|P1+A|calibration\endcsname{0.993}
\expandafter\def\csname cvlo@g1.TPR_default|craw_tp30|P1+A|calibration\endcsname{98.3}
\expandafter\def\csname cvhi@g1.TPR_default|craw_tp30|P1+A|calibration\endcsname{100.0}
\expandafter\def\csname cvn@g1.TPR_default|craw_tp30|P1+A|calibration\endcsname{298}
\expandafter\def\csname cvd@g1.TPR_default|craw_tp30|P1+A|calibration\endcsname{300}
\expandafter\def\csname cv@g1.TPR_default|craw_tp30|P1|appraisal\endcsname{0.993}
\expandafter\def\csname cvlo@g1.TPR_default|craw_tp30|P1|appraisal\endcsname{98.3}
\expandafter\def\csname cvhi@g1.TPR_default|craw_tp30|P1|appraisal\endcsname{100.0}
\expandafter\def\csname cvn@g1.TPR_default|craw_tp30|P1|appraisal\endcsname{298}
\expandafter\def\csname cvd@g1.TPR_default|craw_tp30|P1|appraisal\endcsname{300}
\expandafter\def\csname cv@g1.TPR_default|craw_tp30|P1|calibration\endcsname{1}
\expandafter\def\csname cvlo@g1.TPR_default|craw_tp30|P1|calibration\endcsname{100.0}
\expandafter\def\csname cvhi@g1.TPR_default|craw_tp30|P1|calibration\endcsname{100.0}
\expandafter\def\csname cvn@g1.TPR_default|craw_tp30|P1|calibration\endcsname{300}
\expandafter\def\csname cvd@g1.TPR_default|craw_tp30|P1|calibration\endcsname{300}
\expandafter\def\csname cv@g1.TPR_default|craw_tp30|P2+A|appraisal\endcsname{0.967}
\expandafter\def\csname cvlo@g1.TPR_default|craw_tp30|P2+A|appraisal\endcsname{94.4}
\expandafter\def\csname cvhi@g1.TPR_default|craw_tp30|P2+A|appraisal\endcsname{98.7}
\expandafter\def\csname cvn@g1.TPR_default|craw_tp30|P2+A|appraisal\endcsname{290}
\expandafter\def\csname cvd@g1.TPR_default|craw_tp30|P2+A|appraisal\endcsname{300}
\expandafter\def\csname cv@g1.TPR_default|craw_tp30|P2+A|calibration\endcsname{0.987}
\expandafter\def\csname cvlo@g1.TPR_default|craw_tp30|P2+A|calibration\endcsname{97.3}
\expandafter\def\csname cvhi@g1.TPR_default|craw_tp30|P2+A|calibration\endcsname{99.7}
\expandafter\def\csname cvn@g1.TPR_default|craw_tp30|P2+A|calibration\endcsname{296}
\expandafter\def\csname cvd@g1.TPR_default|craw_tp30|P2+A|calibration\endcsname{300}
\expandafter\def\csname cv@g1.TPR_default|craw_tp30|P2|appraisal\endcsname{0.977}
\expandafter\def\csname cvlo@g1.TPR_default|craw_tp30|P2|appraisal\endcsname{96.0}
\expandafter\def\csname cvhi@g1.TPR_default|craw_tp30|P2|appraisal\endcsname{99.3}
\expandafter\def\csname cvn@g1.TPR_default|craw_tp30|P2|appraisal\endcsname{293}
\expandafter\def\csname cvd@g1.TPR_default|craw_tp30|P2|appraisal\endcsname{300}
\expandafter\def\csname cv@g1.TPR_default|craw_tp30|P2|calibration\endcsname{1}
\expandafter\def\csname cvlo@g1.TPR_default|craw_tp30|P2|calibration\endcsname{100.0}
\expandafter\def\csname cvhi@g1.TPR_default|craw_tp30|P2|calibration\endcsname{100.0}
\expandafter\def\csname cvn@g1.TPR_default|craw_tp30|P2|calibration\endcsname{300}
\expandafter\def\csname cvd@g1.TPR_default|craw_tp30|P2|calibration\endcsname{300}
\expandafter\def\csname cv@g1.TPR_default|craw_tp30|P3+A|appraisal\endcsname{0.89}
\expandafter\def\csname cvlo@g1.TPR_default|craw_tp30|P3+A|appraisal\endcsname{84.0}
\expandafter\def\csname cvhi@g1.TPR_default|craw_tp30|P3+A|appraisal\endcsname{93.6}
\expandafter\def\csname cvn@g1.TPR_default|craw_tp30|P3+A|appraisal\endcsname{267}
\expandafter\def\csname cvd@g1.TPR_default|craw_tp30|P3+A|appraisal\endcsname{300}
\expandafter\def\csname cv@g1.TPR_default|craw_tp30|P3+A|calibration\endcsname{0.957}
\expandafter\def\csname cvlo@g1.TPR_default|craw_tp30|P3+A|calibration\endcsname{92.4}
\expandafter\def\csname cvhi@g1.TPR_default|craw_tp30|P3+A|calibration\endcsname{98.3}
\expandafter\def\csname cvn@g1.TPR_default|craw_tp30|P3+A|calibration\endcsname{287}
\expandafter\def\csname cvd@g1.TPR_default|craw_tp30|P3+A|calibration\endcsname{300}
\expandafter\def\csname cv@g1.TPR_default|craw_tp30|P3|appraisal\endcsname{0.917}
\expandafter\def\csname cvlo@g1.TPR_default|craw_tp30|P3|appraisal\endcsname{87.4}
\expandafter\def\csname cvhi@g1.TPR_default|craw_tp30|P3|appraisal\endcsname{95.4}
\expandafter\def\csname cvn@g1.TPR_default|craw_tp30|P3|appraisal\endcsname{275}
\expandafter\def\csname cvd@g1.TPR_default|craw_tp30|P3|appraisal\endcsname{300}
\expandafter\def\csname cv@g1.TPR_default|craw_tp30|P3|calibration\endcsname{0.953}
\expandafter\def\csname cvlo@g1.TPR_default|craw_tp30|P3|calibration\endcsname{92.5}
\expandafter\def\csname cvhi@g1.TPR_default|craw_tp30|P3|calibration\endcsname{97.7}
\expandafter\def\csname cvn@g1.TPR_default|craw_tp30|P3|calibration\endcsname{286}
\expandafter\def\csname cvd@g1.TPR_default|craw_tp30|P3|calibration\endcsname{300}
\expandafter\def\csname cv@g1.TPR_default|craw_tp30|P4a+A|appraisal\endcsname{0.813}
\expandafter\def\csname cvlo@g1.TPR_default|craw_tp30|P4a+A|appraisal\endcsname{76.0}
\expandafter\def\csname cvhi@g1.TPR_default|craw_tp30|P4a+A|appraisal\endcsname{86.4}
\expandafter\def\csname cvn@g1.TPR_default|craw_tp30|P4a+A|appraisal\endcsname{244}
\expandafter\def\csname cvd@g1.TPR_default|craw_tp30|P4a+A|appraisal\endcsname{300}
\expandafter\def\csname cv@g1.TPR_default|craw_tp30|P4a+A|calibration\endcsname{0.867}
\expandafter\def\csname cvlo@g1.TPR_default|craw_tp30|P4a+A|calibration\endcsname{82.2}
\expandafter\def\csname cvhi@g1.TPR_default|craw_tp30|P4a+A|calibration\endcsname{90.9}
\expandafter\def\csname cvn@g1.TPR_default|craw_tp30|P4a+A|calibration\endcsname{260}
\expandafter\def\csname cvd@g1.TPR_default|craw_tp30|P4a+A|calibration\endcsname{300}
\expandafter\def\csname cv@g1.TPR_default|craw_tp30|P4a|appraisal\endcsname{0.84}
\expandafter\def\csname cvlo@g1.TPR_default|craw_tp30|P4a|appraisal\endcsname{78.7}
\expandafter\def\csname cvhi@g1.TPR_default|craw_tp30|P4a|appraisal\endcsname{88.9}
\expandafter\def\csname cvn@g1.TPR_default|craw_tp30|P4a|appraisal\endcsname{252}
\expandafter\def\csname cvd@g1.TPR_default|craw_tp30|P4a|appraisal\endcsname{300}
\expandafter\def\csname cv@g1.TPR_default|craw_tp30|P4a|calibration\endcsname{0.913}
\expandafter\def\csname cvlo@g1.TPR_default|craw_tp30|P4a|calibration\endcsname{87.6}
\expandafter\def\csname cvhi@g1.TPR_default|craw_tp30|P4a|calibration\endcsname{94.7}
\expandafter\def\csname cvn@g1.TPR_default|craw_tp30|P4a|calibration\endcsname{274}
\expandafter\def\csname cvd@g1.TPR_default|craw_tp30|P4a|calibration\endcsname{300}
\expandafter\def\csname cv@g1.TPR_default|craw_tp30|clean|appraisal\endcsname{1}
\expandafter\def\csname cvlo@g1.TPR_default|craw_tp30|clean|appraisal\endcsname{100.0}
\expandafter\def\csname cvhi@g1.TPR_default|craw_tp30|clean|appraisal\endcsname{100.0}
\expandafter\def\csname cvn@g1.TPR_default|craw_tp30|clean|appraisal\endcsname{300}
\expandafter\def\csname cvd@g1.TPR_default|craw_tp30|clean|appraisal\endcsname{300}
\expandafter\def\csname cv@g1.TPR_default|craw_tp30|clean|calibration\endcsname{1}
\expandafter\def\csname cvlo@g1.TPR_default|craw_tp30|clean|calibration\endcsname{100.0}
\expandafter\def\csname cvhi@g1.TPR_default|craw_tp30|clean|calibration\endcsname{100.0}
\expandafter\def\csname cvn@g1.TPR_default|craw_tp30|clean|calibration\endcsname{300}
\expandafter\def\csname cvd@g1.TPR_default|craw_tp30|clean|calibration\endcsname{300}
\expandafter\def\csname cv@g1.TPR_default|craw_tp50|C0|appraisal\endcsname{0.997}
\expandafter\def\csname cvlo@g1.TPR_default|craw_tp50|C0|appraisal\endcsname{99.0}
\expandafter\def\csname cvhi@g1.TPR_default|craw_tp50|C0|appraisal\endcsname{100.0}
\expandafter\def\csname cvn@g1.TPR_default|craw_tp50|C0|appraisal\endcsname{299}
\expandafter\def\csname cvd@g1.TPR_default|craw_tp50|C0|appraisal\endcsname{300}
\expandafter\def\csname cv@g1.TPR_default|craw_tp50|C0|calibration\endcsname{1}
\expandafter\def\csname cvlo@g1.TPR_default|craw_tp50|C0|calibration\endcsname{100.0}
\expandafter\def\csname cvhi@g1.TPR_default|craw_tp50|C0|calibration\endcsname{100.0}
\expandafter\def\csname cvn@g1.TPR_default|craw_tp50|C0|calibration\endcsname{300}
\expandafter\def\csname cvd@g1.TPR_default|craw_tp50|C0|calibration\endcsname{300}
\expandafter\def\csname cv@g1.TPR_default|craw_tp50|P1+A|appraisal\endcsname{0.837}
\expandafter\def\csname cvlo@g1.TPR_default|craw_tp50|P1+A|appraisal\endcsname{79.0}
\expandafter\def\csname cvhi@g1.TPR_default|craw_tp50|P1+A|appraisal\endcsname{88.2}
\expandafter\def\csname cvn@g1.TPR_default|craw_tp50|P1+A|appraisal\endcsname{251}
\expandafter\def\csname cvd@g1.TPR_default|craw_tp50|P1+A|appraisal\endcsname{300}
\expandafter\def\csname cv@g1.TPR_default|craw_tp50|P1+A|calibration\endcsname{0.92}
\expandafter\def\csname cvlo@g1.TPR_default|craw_tp50|P1+A|calibration\endcsname{88.4}
\expandafter\def\csname cvhi@g1.TPR_default|craw_tp50|P1+A|calibration\endcsname{95.0}
\expandafter\def\csname cvn@g1.TPR_default|craw_tp50|P1+A|calibration\endcsname{276}
\expandafter\def\csname cvd@g1.TPR_default|craw_tp50|P1+A|calibration\endcsname{300}
\expandafter\def\csname cv@g1.TPR_default|craw_tp50|P1|appraisal\endcsname{0.87}
\expandafter\def\csname cvlo@g1.TPR_default|craw_tp50|P1|appraisal\endcsname{82.5}
\expandafter\def\csname cvhi@g1.TPR_default|craw_tp50|P1|appraisal\endcsname{91.3}
\expandafter\def\csname cvn@g1.TPR_default|craw_tp50|P1|appraisal\endcsname{261}
\expandafter\def\csname cvd@g1.TPR_default|craw_tp50|P1|appraisal\endcsname{300}
\expandafter\def\csname cv@g1.TPR_default|craw_tp50|P1|calibration\endcsname{0.96}
\expandafter\def\csname cvlo@g1.TPR_default|craw_tp50|P1|calibration\endcsname{93.6}
\expandafter\def\csname cvhi@g1.TPR_default|craw_tp50|P1|calibration\endcsname{98.0}
\expandafter\def\csname cvn@g1.TPR_default|craw_tp50|P1|calibration\endcsname{288}
\expandafter\def\csname cvd@g1.TPR_default|craw_tp50|P1|calibration\endcsname{300}
\expandafter\def\csname cv@g1.TPR_default|craw_tp50|P2+A|appraisal\endcsname{0.767}
\expandafter\def\csname cvlo@g1.TPR_default|craw_tp50|P2+A|appraisal\endcsname{71.5}
\expandafter\def\csname cvhi@g1.TPR_default|craw_tp50|P2+A|appraisal\endcsname{81.6}
\expandafter\def\csname cvn@g1.TPR_default|craw_tp50|P2+A|appraisal\endcsname{230}
\expandafter\def\csname cvd@g1.TPR_default|craw_tp50|P2+A|appraisal\endcsname{300}
\expandafter\def\csname cv@g1.TPR_default|craw_tp50|P2+A|calibration\endcsname{0.86}
\expandafter\def\csname cvlo@g1.TPR_default|craw_tp50|P2+A|calibration\endcsname{81.5}
\expandafter\def\csname cvhi@g1.TPR_default|craw_tp50|P2+A|calibration\endcsname{90.3}
\expandafter\def\csname cvn@g1.TPR_default|craw_tp50|P2+A|calibration\endcsname{258}
\expandafter\def\csname cvd@g1.TPR_default|craw_tp50|P2+A|calibration\endcsname{300}
\expandafter\def\csname cv@g1.TPR_default|craw_tp50|P2|appraisal\endcsname{0.867}
\expandafter\def\csname cvlo@g1.TPR_default|craw_tp50|P2|appraisal\endcsname{82.5}
\expandafter\def\csname cvhi@g1.TPR_default|craw_tp50|P2|appraisal\endcsname{90.7}
\expandafter\def\csname cvn@g1.TPR_default|craw_tp50|P2|appraisal\endcsname{260}
\expandafter\def\csname cvd@g1.TPR_default|craw_tp50|P2|appraisal\endcsname{300}
\expandafter\def\csname cv@g1.TPR_default|craw_tp50|P2|calibration\endcsname{0.92}
\expandafter\def\csname cvlo@g1.TPR_default|craw_tp50|P2|calibration\endcsname{88.7}
\expandafter\def\csname cvhi@g1.TPR_default|craw_tp50|P2|calibration\endcsname{95.0}
\expandafter\def\csname cvn@g1.TPR_default|craw_tp50|P2|calibration\endcsname{276}
\expandafter\def\csname cvd@g1.TPR_default|craw_tp50|P2|calibration\endcsname{300}
\expandafter\def\csname cv@g1.TPR_default|craw_tp50|P3+A|appraisal\endcsname{0.65}
\expandafter\def\csname cvlo@g1.TPR_default|craw_tp50|P3+A|appraisal\endcsname{58.9}
\expandafter\def\csname cvhi@g1.TPR_default|craw_tp50|P3+A|appraisal\endcsname{71.1}
\expandafter\def\csname cvn@g1.TPR_default|craw_tp50|P3+A|appraisal\endcsname{195}
\expandafter\def\csname cvd@g1.TPR_default|craw_tp50|P3+A|appraisal\endcsname{300}
\expandafter\def\csname cv@g1.TPR_default|craw_tp50|P3+A|calibration\endcsname{0.76}
\expandafter\def\csname cvlo@g1.TPR_default|craw_tp50|P3+A|calibration\endcsname{70.3}
\expandafter\def\csname cvhi@g1.TPR_default|craw_tp50|P3+A|calibration\endcsname{81.5}
\expandafter\def\csname cvn@g1.TPR_default|craw_tp50|P3+A|calibration\endcsname{228}
\expandafter\def\csname cvd@g1.TPR_default|craw_tp50|P3+A|calibration\endcsname{300}
\expandafter\def\csname cv@g1.TPR_default|craw_tp50|P3|appraisal\endcsname{0.697}
\expandafter\def\csname cvlo@g1.TPR_default|craw_tp50|P3|appraisal\endcsname{63.2}
\expandafter\def\csname cvhi@g1.TPR_default|craw_tp50|P3|appraisal\endcsname{76.2}
\expandafter\def\csname cvn@g1.TPR_default|craw_tp50|P3|appraisal\endcsname{209}
\expandafter\def\csname cvd@g1.TPR_default|craw_tp50|P3|appraisal\endcsname{300}
\expandafter\def\csname cv@g1.TPR_default|craw_tp50|P3|calibration\endcsname{0.793}
\expandafter\def\csname cvlo@g1.TPR_default|craw_tp50|P3|calibration\endcsname{73.9}
\expandafter\def\csname cvhi@g1.TPR_default|craw_tp50|P3|calibration\endcsname{84.3}
\expandafter\def\csname cvn@g1.TPR_default|craw_tp50|P3|calibration\endcsname{238}
\expandafter\def\csname cvd@g1.TPR_default|craw_tp50|P3|calibration\endcsname{300}
\expandafter\def\csname cv@g1.TPR_default|craw_tp50|P4a+A|appraisal\endcsname{0.433}
\expandafter\def\csname cvlo@g1.TPR_default|craw_tp50|P4a+A|appraisal\endcsname{37.0}
\expandafter\def\csname cvhi@g1.TPR_default|craw_tp50|P4a+A|appraisal\endcsname{49.8}
\expandafter\def\csname cvn@g1.TPR_default|craw_tp50|P4a+A|appraisal\endcsname{130}
\expandafter\def\csname cvd@g1.TPR_default|craw_tp50|P4a+A|appraisal\endcsname{300}
\expandafter\def\csname cv@g1.TPR_default|craw_tp50|P4a+A|calibration\endcsname{0.56}
\expandafter\def\csname cvlo@g1.TPR_default|craw_tp50|P4a+A|calibration\endcsname{49.5}
\expandafter\def\csname cvhi@g1.TPR_default|craw_tp50|P4a+A|calibration\endcsname{62.7}
\expandafter\def\csname cvn@g1.TPR_default|craw_tp50|P4a+A|calibration\endcsname{168}
\expandafter\def\csname cvd@g1.TPR_default|craw_tp50|P4a+A|calibration\endcsname{300}
\expandafter\def\csname cv@g1.TPR_default|craw_tp50|P4a|appraisal\endcsname{0.527}
\expandafter\def\csname cvlo@g1.TPR_default|craw_tp50|P4a|appraisal\endcsname{45.8}
\expandafter\def\csname cvhi@g1.TPR_default|craw_tp50|P4a|appraisal\endcsname{59.5}
\expandafter\def\csname cvn@g1.TPR_default|craw_tp50|P4a|appraisal\endcsname{158}
\expandafter\def\csname cvd@g1.TPR_default|craw_tp50|P4a|appraisal\endcsname{300}
\expandafter\def\csname cv@g1.TPR_default|craw_tp50|P4a|calibration\endcsname{0.61}
\expandafter\def\csname cvlo@g1.TPR_default|craw_tp50|P4a|calibration\endcsname{54.5}
\expandafter\def\csname cvhi@g1.TPR_default|craw_tp50|P4a|calibration\endcsname{67.3}
\expandafter\def\csname cvn@g1.TPR_default|craw_tp50|P4a|calibration\endcsname{183}
\expandafter\def\csname cvd@g1.TPR_default|craw_tp50|P4a|calibration\endcsname{300}
\expandafter\def\csname cv@g1.TPR_default|craw_tp50|clean|appraisal\endcsname{0.993}
\expandafter\def\csname cvlo@g1.TPR_default|craw_tp50|clean|appraisal\endcsname{98.3}
\expandafter\def\csname cvhi@g1.TPR_default|craw_tp50|clean|appraisal\endcsname{100.0}
\expandafter\def\csname cvn@g1.TPR_default|craw_tp50|clean|appraisal\endcsname{298}
\expandafter\def\csname cvd@g1.TPR_default|craw_tp50|clean|appraisal\endcsname{300}
\expandafter\def\csname cv@g1.TPR_default|craw_tp50|clean|calibration\endcsname{1}
\expandafter\def\csname cvlo@g1.TPR_default|craw_tp50|clean|calibration\endcsname{100.0}
\expandafter\def\csname cvhi@g1.TPR_default|craw_tp50|clean|calibration\endcsname{100.0}
\expandafter\def\csname cvn@g1.TPR_default|craw_tp50|clean|calibration\endcsname{300}
\expandafter\def\csname cvd@g1.TPR_default|craw_tp50|clean|calibration\endcsname{300}
\expandafter\def\csname cv@g1.TPR_default|craw|C0+A|appraisal\endcsname{1}
\expandafter\def\csname cvlo@g1.TPR_default|craw|C0+A|appraisal\endcsname{100.0}
\expandafter\def\csname cvhi@g1.TPR_default|craw|C0+A|appraisal\endcsname{100.0}
\expandafter\def\csname cvn@g1.TPR_default|craw|C0+A|appraisal\endcsname{300}
\expandafter\def\csname cvd@g1.TPR_default|craw|C0+A|appraisal\endcsname{300}
\expandafter\def\csname cv@g1.TPR_default|craw|C0+A|calibration\endcsname{1}
\expandafter\def\csname cvlo@g1.TPR_default|craw|C0+A|calibration\endcsname{100.0}
\expandafter\def\csname cvhi@g1.TPR_default|craw|C0+A|calibration\endcsname{100.0}
\expandafter\def\csname cvn@g1.TPR_default|craw|C0+A|calibration\endcsname{300}
\expandafter\def\csname cvd@g1.TPR_default|craw|C0+A|calibration\endcsname{300}
\expandafter\def\csname cv@g1.TPR_default|craw|C0|appraisal\endcsname{1}
\expandafter\def\csname cvlo@g1.TPR_default|craw|C0|appraisal\endcsname{100.0}
\expandafter\def\csname cvhi@g1.TPR_default|craw|C0|appraisal\endcsname{100.0}
\expandafter\def\csname cvn@g1.TPR_default|craw|C0|appraisal\endcsname{300}
\expandafter\def\csname cvd@g1.TPR_default|craw|C0|appraisal\endcsname{300}
\expandafter\def\csname cv@g1.TPR_default|craw|C0|calibration\endcsname{1}
\expandafter\def\csname cvlo@g1.TPR_default|craw|C0|calibration\endcsname{100.0}
\expandafter\def\csname cvhi@g1.TPR_default|craw|C0|calibration\endcsname{100.0}
\expandafter\def\csname cvn@g1.TPR_default|craw|C0|calibration\endcsname{300}
\expandafter\def\csname cvd@g1.TPR_default|craw|C0|calibration\endcsname{300}
\expandafter\def\csname cv@g1.TPR_default|craw|C1a|appraisal\endcsname{1}
\expandafter\def\csname cvlo@g1.TPR_default|craw|C1a|appraisal\endcsname{100.0}
\expandafter\def\csname cvhi@g1.TPR_default|craw|C1a|appraisal\endcsname{100.0}
\expandafter\def\csname cvn@g1.TPR_default|craw|C1a|appraisal\endcsname{300}
\expandafter\def\csname cvd@g1.TPR_default|craw|C1a|appraisal\endcsname{300}
\expandafter\def\csname cv@g1.TPR_default|craw|C1a|calibration\endcsname{1}
\expandafter\def\csname cvlo@g1.TPR_default|craw|C1a|calibration\endcsname{100.0}
\expandafter\def\csname cvhi@g1.TPR_default|craw|C1a|calibration\endcsname{100.0}
\expandafter\def\csname cvn@g1.TPR_default|craw|C1a|calibration\endcsname{300}
\expandafter\def\csname cvd@g1.TPR_default|craw|C1a|calibration\endcsname{300}
\expandafter\def\csname cv@g1.TPR_default|craw|C1b+A|appraisal\endcsname{1}
\expandafter\def\csname cvlo@g1.TPR_default|craw|C1b+A|appraisal\endcsname{100.0}
\expandafter\def\csname cvhi@g1.TPR_default|craw|C1b+A|appraisal\endcsname{100.0}
\expandafter\def\csname cvn@g1.TPR_default|craw|C1b+A|appraisal\endcsname{300}
\expandafter\def\csname cvd@g1.TPR_default|craw|C1b+A|appraisal\endcsname{300}
\expandafter\def\csname cv@g1.TPR_default|craw|C1b+A|calibration\endcsname{1}
\expandafter\def\csname cvlo@g1.TPR_default|craw|C1b+A|calibration\endcsname{100.0}
\expandafter\def\csname cvhi@g1.TPR_default|craw|C1b+A|calibration\endcsname{100.0}
\expandafter\def\csname cvn@g1.TPR_default|craw|C1b+A|calibration\endcsname{300}
\expandafter\def\csname cvd@g1.TPR_default|craw|C1b+A|calibration\endcsname{300}
\expandafter\def\csname cv@g1.TPR_default|craw|C1b|appraisal\endcsname{1}
\expandafter\def\csname cvlo@g1.TPR_default|craw|C1b|appraisal\endcsname{100.0}
\expandafter\def\csname cvhi@g1.TPR_default|craw|C1b|appraisal\endcsname{100.0}
\expandafter\def\csname cvn@g1.TPR_default|craw|C1b|appraisal\endcsname{300}
\expandafter\def\csname cvd@g1.TPR_default|craw|C1b|appraisal\endcsname{300}
\expandafter\def\csname cv@g1.TPR_default|craw|C1b|calibration\endcsname{1}
\expandafter\def\csname cvlo@g1.TPR_default|craw|C1b|calibration\endcsname{100.0}
\expandafter\def\csname cvhi@g1.TPR_default|craw|C1b|calibration\endcsname{100.0}
\expandafter\def\csname cvn@g1.TPR_default|craw|C1b|calibration\endcsname{300}
\expandafter\def\csname cvd@g1.TPR_default|craw|C1b|calibration\endcsname{300}
\expandafter\def\csname cv@g1.TPR_default|craw|O16|appraisal\endcsname{1}
\expandafter\def\csname cvlo@g1.TPR_default|craw|O16|appraisal\endcsname{100.0}
\expandafter\def\csname cvhi@g1.TPR_default|craw|O16|appraisal\endcsname{100.0}
\expandafter\def\csname cvn@g1.TPR_default|craw|O16|appraisal\endcsname{300}
\expandafter\def\csname cvd@g1.TPR_default|craw|O16|appraisal\endcsname{300}
\expandafter\def\csname cv@g1.TPR_default|craw|O16|calibration\endcsname{1}
\expandafter\def\csname cvlo@g1.TPR_default|craw|O16|calibration\endcsname{100.0}
\expandafter\def\csname cvhi@g1.TPR_default|craw|O16|calibration\endcsname{100.0}
\expandafter\def\csname cvn@g1.TPR_default|craw|O16|calibration\endcsname{300}
\expandafter\def\csname cvd@g1.TPR_default|craw|O16|calibration\endcsname{300}
\expandafter\def\csname cv@g1.TPR_default|craw|P1+A|appraisal\endcsname{1}
\expandafter\def\csname cvlo@g1.TPR_default|craw|P1+A|appraisal\endcsname{100.0}
\expandafter\def\csname cvhi@g1.TPR_default|craw|P1+A|appraisal\endcsname{100.0}
\expandafter\def\csname cvn@g1.TPR_default|craw|P1+A|appraisal\endcsname{300}
\expandafter\def\csname cvd@g1.TPR_default|craw|P1+A|appraisal\endcsname{300}
\expandafter\def\csname cv@g1.TPR_default|craw|P1+A|calibration\endcsname{1}
\expandafter\def\csname cvlo@g1.TPR_default|craw|P1+A|calibration\endcsname{100.0}
\expandafter\def\csname cvhi@g1.TPR_default|craw|P1+A|calibration\endcsname{100.0}
\expandafter\def\csname cvn@g1.TPR_default|craw|P1+A|calibration\endcsname{300}
\expandafter\def\csname cvd@g1.TPR_default|craw|P1+A|calibration\endcsname{300}
\expandafter\def\csname cv@g1.TPR_default|craw|P1|appraisal\endcsname{1}
\expandafter\def\csname cvlo@g1.TPR_default|craw|P1|appraisal\endcsname{100.0}
\expandafter\def\csname cvhi@g1.TPR_default|craw|P1|appraisal\endcsname{100.0}
\expandafter\def\csname cvn@g1.TPR_default|craw|P1|appraisal\endcsname{300}
\expandafter\def\csname cvd@g1.TPR_default|craw|P1|appraisal\endcsname{300}
\expandafter\def\csname cv@g1.TPR_default|craw|P1|calibration\endcsname{1}
\expandafter\def\csname cvlo@g1.TPR_default|craw|P1|calibration\endcsname{100.0}
\expandafter\def\csname cvhi@g1.TPR_default|craw|P1|calibration\endcsname{100.0}
\expandafter\def\csname cvn@g1.TPR_default|craw|P1|calibration\endcsname{300}
\expandafter\def\csname cvd@g1.TPR_default|craw|P1|calibration\endcsname{300}
\expandafter\def\csname cv@g1.TPR_default|craw|P2+A|appraisal\endcsname{1}
\expandafter\def\csname cvlo@g1.TPR_default|craw|P2+A|appraisal\endcsname{100.0}
\expandafter\def\csname cvhi@g1.TPR_default|craw|P2+A|appraisal\endcsname{100.0}
\expandafter\def\csname cvn@g1.TPR_default|craw|P2+A|appraisal\endcsname{300}
\expandafter\def\csname cvd@g1.TPR_default|craw|P2+A|appraisal\endcsname{300}
\expandafter\def\csname cv@g1.TPR_default|craw|P2+A|calibration\endcsname{1}
\expandafter\def\csname cvlo@g1.TPR_default|craw|P2+A|calibration\endcsname{100.0}
\expandafter\def\csname cvhi@g1.TPR_default|craw|P2+A|calibration\endcsname{100.0}
\expandafter\def\csname cvn@g1.TPR_default|craw|P2+A|calibration\endcsname{300}
\expandafter\def\csname cvd@g1.TPR_default|craw|P2+A|calibration\endcsname{300}
\expandafter\def\csname cv@g1.TPR_default|craw|P2|appraisal\endcsname{1}
\expandafter\def\csname cvlo@g1.TPR_default|craw|P2|appraisal\endcsname{100.0}
\expandafter\def\csname cvhi@g1.TPR_default|craw|P2|appraisal\endcsname{100.0}
\expandafter\def\csname cvn@g1.TPR_default|craw|P2|appraisal\endcsname{300}
\expandafter\def\csname cvd@g1.TPR_default|craw|P2|appraisal\endcsname{300}
\expandafter\def\csname cv@g1.TPR_default|craw|P2|calibration\endcsname{1}
\expandafter\def\csname cvlo@g1.TPR_default|craw|P2|calibration\endcsname{100.0}
\expandafter\def\csname cvhi@g1.TPR_default|craw|P2|calibration\endcsname{100.0}
\expandafter\def\csname cvn@g1.TPR_default|craw|P2|calibration\endcsname{300}
\expandafter\def\csname cvd@g1.TPR_default|craw|P2|calibration\endcsname{300}
\expandafter\def\csname cv@g1.TPR_default|craw|P3+A|appraisal\endcsname{0.997}
\expandafter\def\csname cvlo@g1.TPR_default|craw|P3+A|appraisal\endcsname{99.0}
\expandafter\def\csname cvhi@g1.TPR_default|craw|P3+A|appraisal\endcsname{100.0}
\expandafter\def\csname cvn@g1.TPR_default|craw|P3+A|appraisal\endcsname{299}
\expandafter\def\csname cvd@g1.TPR_default|craw|P3+A|appraisal\endcsname{300}
\expandafter\def\csname cv@g1.TPR_default|craw|P3+A|calibration\endcsname{0.993}
\expandafter\def\csname cvlo@g1.TPR_default|craw|P3+A|calibration\endcsname{98.3}
\expandafter\def\csname cvhi@g1.TPR_default|craw|P3+A|calibration\endcsname{100.0}
\expandafter\def\csname cvn@g1.TPR_default|craw|P3+A|calibration\endcsname{298}
\expandafter\def\csname cvd@g1.TPR_default|craw|P3+A|calibration\endcsname{300}
\expandafter\def\csname cv@g1.TPR_default|craw|P3|appraisal\endcsname{0.993}
\expandafter\def\csname cvlo@g1.TPR_default|craw|P3|appraisal\endcsname{98.3}
\expandafter\def\csname cvhi@g1.TPR_default|craw|P3|appraisal\endcsname{100.0}
\expandafter\def\csname cvn@g1.TPR_default|craw|P3|appraisal\endcsname{298}
\expandafter\def\csname cvd@g1.TPR_default|craw|P3|appraisal\endcsname{300}
\expandafter\def\csname cv@g1.TPR_default|craw|P3|calibration\endcsname{1}
\expandafter\def\csname cvlo@g1.TPR_default|craw|P3|calibration\endcsname{100.0}
\expandafter\def\csname cvhi@g1.TPR_default|craw|P3|calibration\endcsname{100.0}
\expandafter\def\csname cvn@g1.TPR_default|craw|P3|calibration\endcsname{300}
\expandafter\def\csname cvd@g1.TPR_default|craw|P3|calibration\endcsname{300}
\expandafter\def\csname cv@g1.TPR_default|craw|P4a+A|appraisal\endcsname{0.99}
\expandafter\def\csname cvlo@g1.TPR_default|craw|P4a+A|appraisal\endcsname{97.7}
\expandafter\def\csname cvhi@g1.TPR_default|craw|P4a+A|appraisal\endcsname{100.0}
\expandafter\def\csname cvn@g1.TPR_default|craw|P4a+A|appraisal\endcsname{297}
\expandafter\def\csname cvd@g1.TPR_default|craw|P4a+A|appraisal\endcsname{300}
\expandafter\def\csname cv@g1.TPR_default|craw|P4a+A|calibration\endcsname{0.98}
\expandafter\def\csname cvlo@g1.TPR_default|craw|P4a+A|calibration\endcsname{96.3}
\expandafter\def\csname cvhi@g1.TPR_default|craw|P4a+A|calibration\endcsname{99.3}
\expandafter\def\csname cvn@g1.TPR_default|craw|P4a+A|calibration\endcsname{294}
\expandafter\def\csname cvd@g1.TPR_default|craw|P4a+A|calibration\endcsname{300}
\expandafter\def\csname cv@g1.TPR_default|craw|P4a|appraisal\endcsname{0.98}
\expandafter\def\csname cvlo@g1.TPR_default|craw|P4a|appraisal\endcsname{96.3}
\expandafter\def\csname cvhi@g1.TPR_default|craw|P4a|appraisal\endcsname{99.3}
\expandafter\def\csname cvn@g1.TPR_default|craw|P4a|appraisal\endcsname{294}
\expandafter\def\csname cvd@g1.TPR_default|craw|P4a|appraisal\endcsname{300}
\expandafter\def\csname cv@g1.TPR_default|craw|P4a|calibration\endcsname{0.993}
\expandafter\def\csname cvlo@g1.TPR_default|craw|P4a|calibration\endcsname{98.3}
\expandafter\def\csname cvhi@g1.TPR_default|craw|P4a|calibration\endcsname{100.0}
\expandafter\def\csname cvn@g1.TPR_default|craw|P4a|calibration\endcsname{298}
\expandafter\def\csname cvd@g1.TPR_default|craw|P4a|calibration\endcsname{300}
\expandafter\def\csname cv@g1.TPR_default|craw|P5|appraisal\endcsname{1}
\expandafter\def\csname cvlo@g1.TPR_default|craw|P5|appraisal\endcsname{100.0}
\expandafter\def\csname cvhi@g1.TPR_default|craw|P5|appraisal\endcsname{100.0}
\expandafter\def\csname cvn@g1.TPR_default|craw|P5|appraisal\endcsname{300}
\expandafter\def\csname cvd@g1.TPR_default|craw|P5|appraisal\endcsname{300}
\expandafter\def\csname cv@g1.TPR_default|craw|P5|calibration\endcsname{1}
\expandafter\def\csname cvlo@g1.TPR_default|craw|P5|calibration\endcsname{100.0}
\expandafter\def\csname cvhi@g1.TPR_default|craw|P5|calibration\endcsname{100.0}
\expandafter\def\csname cvn@g1.TPR_default|craw|P5|calibration\endcsname{300}
\expandafter\def\csname cvd@g1.TPR_default|craw|P5|calibration\endcsname{300}
\expandafter\def\csname cv@g1.TPR_default|craw|R-NT|appraisal\endcsname{1}
\expandafter\def\csname cvlo@g1.TPR_default|craw|R-NT|appraisal\endcsname{100.0}
\expandafter\def\csname cvhi@g1.TPR_default|craw|R-NT|appraisal\endcsname{100.0}
\expandafter\def\csname cvn@g1.TPR_default|craw|R-NT|appraisal\endcsname{300}
\expandafter\def\csname cvd@g1.TPR_default|craw|R-NT|appraisal\endcsname{300}
\expandafter\def\csname cv@g1.TPR_default|craw|R-NT|calibration\endcsname{1}
\expandafter\def\csname cvlo@g1.TPR_default|craw|R-NT|calibration\endcsname{100.0}
\expandafter\def\csname cvhi@g1.TPR_default|craw|R-NT|calibration\endcsname{100.0}
\expandafter\def\csname cvn@g1.TPR_default|craw|R-NT|calibration\endcsname{300}
\expandafter\def\csname cvd@g1.TPR_default|craw|R-NT|calibration\endcsname{300}
\expandafter\def\csname cv@g1.TPR_default|craw|clean|appraisal\endcsname{1}
\expandafter\def\csname cvlo@g1.TPR_default|craw|clean|appraisal\endcsname{100.0}
\expandafter\def\csname cvhi@g1.TPR_default|craw|clean|appraisal\endcsname{100.0}
\expandafter\def\csname cvn@g1.TPR_default|craw|clean|appraisal\endcsname{300}
\expandafter\def\csname cvd@g1.TPR_default|craw|clean|appraisal\endcsname{300}
\expandafter\def\csname cv@g1.TPR_default|craw|clean|calibration\endcsname{1}
\expandafter\def\csname cvlo@g1.TPR_default|craw|clean|calibration\endcsname{100.0}
\expandafter\def\csname cvhi@g1.TPR_default|craw|clean|calibration\endcsname{100.0}
\expandafter\def\csname cvn@g1.TPR_default|craw|clean|calibration\endcsname{300}
\expandafter\def\csname cvd@g1.TPR_default|craw|clean|calibration\endcsname{300}
\expandafter\def\csname cv@g1.TPR_default|perth|C0+A|appraisal\endcsname{1}
\expandafter\def\csname cvlo@g1.TPR_default|perth|C0+A|appraisal\endcsname{100.0}
\expandafter\def\csname cvhi@g1.TPR_default|perth|C0+A|appraisal\endcsname{100.0}
\expandafter\def\csname cvn@g1.TPR_default|perth|C0+A|appraisal\endcsname{300}
\expandafter\def\csname cvd@g1.TPR_default|perth|C0+A|appraisal\endcsname{300}
\expandafter\def\csname cv@g1.TPR_default|perth|C0+A|calibration\endcsname{1}
\expandafter\def\csname cvlo@g1.TPR_default|perth|C0+A|calibration\endcsname{100.0}
\expandafter\def\csname cvhi@g1.TPR_default|perth|C0+A|calibration\endcsname{100.0}
\expandafter\def\csname cvn@g1.TPR_default|perth|C0+A|calibration\endcsname{300}
\expandafter\def\csname cvd@g1.TPR_default|perth|C0+A|calibration\endcsname{300}
\expandafter\def\csname cv@g1.TPR_default|perth|C0|appraisal\endcsname{0.997}
\expandafter\def\csname cvlo@g1.TPR_default|perth|C0|appraisal\endcsname{99.0}
\expandafter\def\csname cvhi@g1.TPR_default|perth|C0|appraisal\endcsname{100.0}
\expandafter\def\csname cvn@g1.TPR_default|perth|C0|appraisal\endcsname{299}
\expandafter\def\csname cvd@g1.TPR_default|perth|C0|appraisal\endcsname{300}
\expandafter\def\csname cv@g1.TPR_default|perth|C0|calibration\endcsname{1}
\expandafter\def\csname cvlo@g1.TPR_default|perth|C0|calibration\endcsname{100.0}
\expandafter\def\csname cvhi@g1.TPR_default|perth|C0|calibration\endcsname{100.0}
\expandafter\def\csname cvn@g1.TPR_default|perth|C0|calibration\endcsname{300}
\expandafter\def\csname cvd@g1.TPR_default|perth|C0|calibration\endcsname{300}
\expandafter\def\csname cv@g1.TPR_default|perth|C1a|appraisal\endcsname{0.997}
\expandafter\def\csname cvlo@g1.TPR_default|perth|C1a|appraisal\endcsname{99.0}
\expandafter\def\csname cvhi@g1.TPR_default|perth|C1a|appraisal\endcsname{100.0}
\expandafter\def\csname cvn@g1.TPR_default|perth|C1a|appraisal\endcsname{299}
\expandafter\def\csname cvd@g1.TPR_default|perth|C1a|appraisal\endcsname{300}
\expandafter\def\csname cv@g1.TPR_default|perth|C1a|calibration\endcsname{1}
\expandafter\def\csname cvlo@g1.TPR_default|perth|C1a|calibration\endcsname{100.0}
\expandafter\def\csname cvhi@g1.TPR_default|perth|C1a|calibration\endcsname{100.0}
\expandafter\def\csname cvn@g1.TPR_default|perth|C1a|calibration\endcsname{300}
\expandafter\def\csname cvd@g1.TPR_default|perth|C1a|calibration\endcsname{300}
\expandafter\def\csname cv@g1.TPR_default|perth|C1b+A|appraisal\endcsname{0.993}
\expandafter\def\csname cvlo@g1.TPR_default|perth|C1b+A|appraisal\endcsname{98.3}
\expandafter\def\csname cvhi@g1.TPR_default|perth|C1b+A|appraisal\endcsname{100.0}
\expandafter\def\csname cvn@g1.TPR_default|perth|C1b+A|appraisal\endcsname{298}
\expandafter\def\csname cvd@g1.TPR_default|perth|C1b+A|appraisal\endcsname{300}
\expandafter\def\csname cv@g1.TPR_default|perth|C1b+A|calibration\endcsname{1}
\expandafter\def\csname cvlo@g1.TPR_default|perth|C1b+A|calibration\endcsname{100.0}
\expandafter\def\csname cvhi@g1.TPR_default|perth|C1b+A|calibration\endcsname{100.0}
\expandafter\def\csname cvn@g1.TPR_default|perth|C1b+A|calibration\endcsname{300}
\expandafter\def\csname cvd@g1.TPR_default|perth|C1b+A|calibration\endcsname{300}
\expandafter\def\csname cv@g1.TPR_default|perth|C1b|appraisal\endcsname{0.997}
\expandafter\def\csname cvlo@g1.TPR_default|perth|C1b|appraisal\endcsname{99.0}
\expandafter\def\csname cvhi@g1.TPR_default|perth|C1b|appraisal\endcsname{100.0}
\expandafter\def\csname cvn@g1.TPR_default|perth|C1b|appraisal\endcsname{299}
\expandafter\def\csname cvd@g1.TPR_default|perth|C1b|appraisal\endcsname{300}
\expandafter\def\csname cv@g1.TPR_default|perth|C1b|calibration\endcsname{1}
\expandafter\def\csname cvlo@g1.TPR_default|perth|C1b|calibration\endcsname{100.0}
\expandafter\def\csname cvhi@g1.TPR_default|perth|C1b|calibration\endcsname{100.0}
\expandafter\def\csname cvn@g1.TPR_default|perth|C1b|calibration\endcsname{300}
\expandafter\def\csname cvd@g1.TPR_default|perth|C1b|calibration\endcsname{300}
\expandafter\def\csname cv@g1.TPR_default|perth|O16|appraisal\endcsname{0.993}
\expandafter\def\csname cvlo@g1.TPR_default|perth|O16|appraisal\endcsname{98.3}
\expandafter\def\csname cvhi@g1.TPR_default|perth|O16|appraisal\endcsname{100.0}
\expandafter\def\csname cvn@g1.TPR_default|perth|O16|appraisal\endcsname{298}
\expandafter\def\csname cvd@g1.TPR_default|perth|O16|appraisal\endcsname{300}
\expandafter\def\csname cv@g1.TPR_default|perth|O16|calibration\endcsname{0.993}
\expandafter\def\csname cvlo@g1.TPR_default|perth|O16|calibration\endcsname{98.3}
\expandafter\def\csname cvhi@g1.TPR_default|perth|O16|calibration\endcsname{100.0}
\expandafter\def\csname cvn@g1.TPR_default|perth|O16|calibration\endcsname{298}
\expandafter\def\csname cvd@g1.TPR_default|perth|O16|calibration\endcsname{300}
\expandafter\def\csname cv@g1.TPR_default|perth|P1+A|appraisal\endcsname{0.877}
\expandafter\def\csname cvlo@g1.TPR_default|perth|P1+A|appraisal\endcsname{82.1}
\expandafter\def\csname cvhi@g1.TPR_default|perth|P1+A|appraisal\endcsname{92.5}
\expandafter\def\csname cvn@g1.TPR_default|perth|P1+A|appraisal\endcsname{263}
\expandafter\def\csname cvd@g1.TPR_default|perth|P1+A|appraisal\endcsname{300}
\expandafter\def\csname cv@g1.TPR_default|perth|P1+A|calibration\endcsname{0.913}
\expandafter\def\csname cvlo@g1.TPR_default|perth|P1+A|calibration\endcsname{86.7}
\expandafter\def\csname cvhi@g1.TPR_default|perth|P1+A|calibration\endcsname{95.1}
\expandafter\def\csname cvn@g1.TPR_default|perth|P1+A|calibration\endcsname{274}
\expandafter\def\csname cvd@g1.TPR_default|perth|P1+A|calibration\endcsname{300}
\expandafter\def\csname cv@g1.TPR_default|perth|P1|appraisal\endcsname{0.953}
\expandafter\def\csname cvlo@g1.TPR_default|perth|P1|appraisal\endcsname{92.4}
\expandafter\def\csname cvhi@g1.TPR_default|perth|P1|appraisal\endcsname{98.0}
\expandafter\def\csname cvn@g1.TPR_default|perth|P1|appraisal\endcsname{286}
\expandafter\def\csname cvd@g1.TPR_default|perth|P1|appraisal\endcsname{300}
\expandafter\def\csname cv@g1.TPR_default|perth|P1|calibration\endcsname{0.977}
\expandafter\def\csname cvlo@g1.TPR_default|perth|P1|calibration\endcsname{95.7}
\expandafter\def\csname cvhi@g1.TPR_default|perth|P1|calibration\endcsname{99.3}
\expandafter\def\csname cvn@g1.TPR_default|perth|P1|calibration\endcsname{293}
\expandafter\def\csname cvd@g1.TPR_default|perth|P1|calibration\endcsname{300}
\expandafter\def\csname cv@g1.TPR_default|perth|P2+A|appraisal\endcsname{0.81}
\expandafter\def\csname cvlo@g1.TPR_default|perth|P2+A|appraisal\endcsname{74.3}
\expandafter\def\csname cvhi@g1.TPR_default|perth|P2+A|appraisal\endcsname{87.2}
\expandafter\def\csname cvn@g1.TPR_default|perth|P2+A|appraisal\endcsname{243}
\expandafter\def\csname cvd@g1.TPR_default|perth|P2+A|appraisal\endcsname{300}
\expandafter\def\csname cv@g1.TPR_default|perth|P2+A|calibration\endcsname{0.837}
\expandafter\def\csname cvlo@g1.TPR_default|perth|P2+A|calibration\endcsname{78.7}
\expandafter\def\csname cvhi@g1.TPR_default|perth|P2+A|calibration\endcsname{88.3}
\expandafter\def\csname cvn@g1.TPR_default|perth|P2+A|calibration\endcsname{251}
\expandafter\def\csname cvd@g1.TPR_default|perth|P2+A|calibration\endcsname{300}
\expandafter\def\csname cv@g1.TPR_default|perth|P2|appraisal\endcsname{0.923}
\expandafter\def\csname cvlo@g1.TPR_default|perth|P2|appraisal\endcsname{89.0}
\expandafter\def\csname cvhi@g1.TPR_default|perth|P2|appraisal\endcsname{95.3}
\expandafter\def\csname cvn@g1.TPR_default|perth|P2|appraisal\endcsname{277}
\expandafter\def\csname cvd@g1.TPR_default|perth|P2|appraisal\endcsname{300}
\expandafter\def\csname cv@g1.TPR_default|perth|P2|calibration\endcsname{0.927}
\expandafter\def\csname cvlo@g1.TPR_default|perth|P2|calibration\endcsname{89.3}
\expandafter\def\csname cvhi@g1.TPR_default|perth|P2|calibration\endcsname{95.7}
\expandafter\def\csname cvn@g1.TPR_default|perth|P2|calibration\endcsname{278}
\expandafter\def\csname cvd@g1.TPR_default|perth|P2|calibration\endcsname{300}
\expandafter\def\csname cv@g1.TPR_default|perth|P3+A|appraisal\endcsname{0.557}
\expandafter\def\csname cvlo@g1.TPR_default|perth|P3+A|appraisal\endcsname{47.2}
\expandafter\def\csname cvhi@g1.TPR_default|perth|P3+A|appraisal\endcsname{64.2}
\expandafter\def\csname cvn@g1.TPR_default|perth|P3+A|appraisal\endcsname{167}
\expandafter\def\csname cvd@g1.TPR_default|perth|P3+A|appraisal\endcsname{300}
\expandafter\def\csname cv@g1.TPR_default|perth|P3+A|calibration\endcsname{0.623}
\expandafter\def\csname cvlo@g1.TPR_default|perth|P3+A|calibration\endcsname{55.0}
\expandafter\def\csname cvhi@g1.TPR_default|perth|P3+A|calibration\endcsname{69.5}
\expandafter\def\csname cvn@g1.TPR_default|perth|P3+A|calibration\endcsname{187}
\expandafter\def\csname cvd@g1.TPR_default|perth|P3+A|calibration\endcsname{300}
\expandafter\def\csname cv@g1.TPR_default|perth|P3|appraisal\endcsname{0.833}
\expandafter\def\csname cvlo@g1.TPR_default|perth|P3|appraisal\endcsname{76.8}
\expandafter\def\csname cvhi@g1.TPR_default|perth|P3|appraisal\endcsname{89.1}
\expandafter\def\csname cvn@g1.TPR_default|perth|P3|appraisal\endcsname{250}
\expandafter\def\csname cvd@g1.TPR_default|perth|P3|appraisal\endcsname{300}
\expandafter\def\csname cv@g1.TPR_default|perth|P3|calibration\endcsname{0.883}
\expandafter\def\csname cvlo@g1.TPR_default|perth|P3|calibration\endcsname{83.1}
\expandafter\def\csname cvhi@g1.TPR_default|perth|P3|calibration\endcsname{92.7}
\expandafter\def\csname cvn@g1.TPR_default|perth|P3|calibration\endcsname{265}
\expandafter\def\csname cvd@g1.TPR_default|perth|P3|calibration\endcsname{300}
\expandafter\def\csname cv@g1.TPR_default|perth|P4a+A|appraisal\endcsname{0.123}
\expandafter\def\csname cvlo@g1.TPR_default|perth|P4a+A|appraisal\endcsname{6.6}
\expandafter\def\csname cvhi@g1.TPR_default|perth|P4a+A|appraisal\endcsname{18.0}
\expandafter\def\csname cvn@g1.TPR_default|perth|P4a+A|appraisal\endcsname{37}
\expandafter\def\csname cvd@g1.TPR_default|perth|P4a+A|appraisal\endcsname{300}
\expandafter\def\csname cv@g1.TPR_default|perth|P4a+A|calibration\endcsname{0.137}
\expandafter\def\csname cvlo@g1.TPR_default|perth|P4a+A|calibration\endcsname{8.1}
\expandafter\def\csname cvhi@g1.TPR_default|perth|P4a+A|calibration\endcsname{20.1}
\expandafter\def\csname cvn@g1.TPR_default|perth|P4a+A|calibration\endcsname{41}
\expandafter\def\csname cvd@g1.TPR_default|perth|P4a+A|calibration\endcsname{300}
\expandafter\def\csname cv@g1.TPR_default|perth|P4a|appraisal\endcsname{0.37}
\expandafter\def\csname cvlo@g1.TPR_default|perth|P4a|appraisal\endcsname{28.1}
\expandafter\def\csname cvhi@g1.TPR_default|perth|P4a|appraisal\endcsname{45.5}
\expandafter\def\csname cvn@g1.TPR_default|perth|P4a|appraisal\endcsname{111}
\expandafter\def\csname cvd@g1.TPR_default|perth|P4a|appraisal\endcsname{300}
\expandafter\def\csname cv@g1.TPR_default|perth|P4a|calibration\endcsname{0.377}
\expandafter\def\csname cvlo@g1.TPR_default|perth|P4a|calibration\endcsname{29.7}
\expandafter\def\csname cvhi@g1.TPR_default|perth|P4a|calibration\endcsname{45.7}
\expandafter\def\csname cvn@g1.TPR_default|perth|P4a|calibration\endcsname{113}
\expandafter\def\csname cvd@g1.TPR_default|perth|P4a|calibration\endcsname{300}
\expandafter\def\csname cv@g1.TPR_default|perth|P5|appraisal\endcsname{0.94}
\expandafter\def\csname cvlo@g1.TPR_default|perth|P5|appraisal\endcsname{90.8}
\expandafter\def\csname cvhi@g1.TPR_default|perth|P5|appraisal\endcsname{97.0}
\expandafter\def\csname cvn@g1.TPR_default|perth|P5|appraisal\endcsname{282}
\expandafter\def\csname cvd@g1.TPR_default|perth|P5|appraisal\endcsname{300}
\expandafter\def\csname cv@g1.TPR_default|perth|P5|calibration\endcsname{0.96}
\expandafter\def\csname cvlo@g1.TPR_default|perth|P5|calibration\endcsname{93.2}
\expandafter\def\csname cvhi@g1.TPR_default|perth|P5|calibration\endcsname{98.4}
\expandafter\def\csname cvn@g1.TPR_default|perth|P5|calibration\endcsname{288}
\expandafter\def\csname cvd@g1.TPR_default|perth|P5|calibration\endcsname{300}
\expandafter\def\csname cv@g1.TPR_default|perth|R-NT|appraisal\endcsname{0.953}
\expandafter\def\csname cvlo@g1.TPR_default|perth|R-NT|appraisal\endcsname{92.6}
\expandafter\def\csname cvhi@g1.TPR_default|perth|R-NT|appraisal\endcsname{97.7}
\expandafter\def\csname cvn@g1.TPR_default|perth|R-NT|appraisal\endcsname{286}
\expandafter\def\csname cvd@g1.TPR_default|perth|R-NT|appraisal\endcsname{300}
\expandafter\def\csname cv@g1.TPR_default|perth|R-NT|calibration\endcsname{0.98}
\expandafter\def\csname cvlo@g1.TPR_default|perth|R-NT|calibration\endcsname{96.0}
\expandafter\def\csname cvhi@g1.TPR_default|perth|R-NT|calibration\endcsname{99.3}
\expandafter\def\csname cvn@g1.TPR_default|perth|R-NT|calibration\endcsname{294}
\expandafter\def\csname cvd@g1.TPR_default|perth|R-NT|calibration\endcsname{300}
\expandafter\def\csname cv@g1.TPR_default|perth|clean|appraisal\endcsname{0.997}
\expandafter\def\csname cvlo@g1.TPR_default|perth|clean|appraisal\endcsname{99.0}
\expandafter\def\csname cvhi@g1.TPR_default|perth|clean|appraisal\endcsname{100.0}
\expandafter\def\csname cvn@g1.TPR_default|perth|clean|appraisal\endcsname{299}
\expandafter\def\csname cvd@g1.TPR_default|perth|clean|appraisal\endcsname{300}
\expandafter\def\csname cv@g1.TPR_default|perth|clean|calibration\endcsname{1}
\expandafter\def\csname cvlo@g1.TPR_default|perth|clean|calibration\endcsname{100.0}
\expandafter\def\csname cvhi@g1.TPR_default|perth|clean|calibration\endcsname{100.0}
\expandafter\def\csname cvn@g1.TPR_default|perth|clean|calibration\endcsname{300}
\expandafter\def\csname cvd@g1.TPR_default|perth|clean|calibration\endcsname{300}
\expandafter\def\csname cv@g1.TPR_default|timbre|C0+A|appraisal\endcsname{1}
\expandafter\def\csname cvlo@g1.TPR_default|timbre|C0+A|appraisal\endcsname{100.0}
\expandafter\def\csname cvhi@g1.TPR_default|timbre|C0+A|appraisal\endcsname{100.0}
\expandafter\def\csname cvn@g1.TPR_default|timbre|C0+A|appraisal\endcsname{300}
\expandafter\def\csname cvd@g1.TPR_default|timbre|C0+A|appraisal\endcsname{300}
\expandafter\def\csname cv@g1.TPR_default|timbre|C0+A|calibration\endcsname{1}
\expandafter\def\csname cvlo@g1.TPR_default|timbre|C0+A|calibration\endcsname{100.0}
\expandafter\def\csname cvhi@g1.TPR_default|timbre|C0+A|calibration\endcsname{100.0}
\expandafter\def\csname cvn@g1.TPR_default|timbre|C0+A|calibration\endcsname{300}
\expandafter\def\csname cvd@g1.TPR_default|timbre|C0+A|calibration\endcsname{300}
\expandafter\def\csname cv@g1.TPR_default|timbre|C0|appraisal\endcsname{1}
\expandafter\def\csname cvlo@g1.TPR_default|timbre|C0|appraisal\endcsname{100.0}
\expandafter\def\csname cvhi@g1.TPR_default|timbre|C0|appraisal\endcsname{100.0}
\expandafter\def\csname cvn@g1.TPR_default|timbre|C0|appraisal\endcsname{300}
\expandafter\def\csname cvd@g1.TPR_default|timbre|C0|appraisal\endcsname{300}
\expandafter\def\csname cv@g1.TPR_default|timbre|C0|calibration\endcsname{1}
\expandafter\def\csname cvlo@g1.TPR_default|timbre|C0|calibration\endcsname{100.0}
\expandafter\def\csname cvhi@g1.TPR_default|timbre|C0|calibration\endcsname{100.0}
\expandafter\def\csname cvn@g1.TPR_default|timbre|C0|calibration\endcsname{300}
\expandafter\def\csname cvd@g1.TPR_default|timbre|C0|calibration\endcsname{300}
\expandafter\def\csname cv@g1.TPR_default|timbre|C1a|appraisal\endcsname{0.853}
\expandafter\def\csname cvlo@g1.TPR_default|timbre|C1a|appraisal\endcsname{81.7}
\expandafter\def\csname cvhi@g1.TPR_default|timbre|C1a|appraisal\endcsname{88.8}
\expandafter\def\csname cvn@g1.TPR_default|timbre|C1a|appraisal\endcsname{256}
\expandafter\def\csname cvd@g1.TPR_default|timbre|C1a|appraisal\endcsname{300}
\expandafter\def\csname cv@g1.TPR_default|timbre|C1a|calibration\endcsname{0.847}
\expandafter\def\csname cvlo@g1.TPR_default|timbre|C1a|calibration\endcsname{80.9}
\expandafter\def\csname cvhi@g1.TPR_default|timbre|C1a|calibration\endcsname{88.2}
\expandafter\def\csname cvn@g1.TPR_default|timbre|C1a|calibration\endcsname{254}
\expandafter\def\csname cvd@g1.TPR_default|timbre|C1a|calibration\endcsname{300}
\expandafter\def\csname cv@g1.TPR_default|timbre|C1b+A|appraisal\endcsname{0.79}
\expandafter\def\csname cvlo@g1.TPR_default|timbre|C1b+A|appraisal\endcsname{74.3}
\expandafter\def\csname cvhi@g1.TPR_default|timbre|C1b+A|appraisal\endcsname{83.5}
\expandafter\def\csname cvn@g1.TPR_default|timbre|C1b+A|appraisal\endcsname{237}
\expandafter\def\csname cvd@g1.TPR_default|timbre|C1b+A|appraisal\endcsname{300}
\expandafter\def\csname cv@g1.TPR_default|timbre|C1b+A|calibration\endcsname{0.703}
\expandafter\def\csname cvlo@g1.TPR_default|timbre|C1b+A|calibration\endcsname{65.0}
\expandafter\def\csname cvhi@g1.TPR_default|timbre|C1b+A|calibration\endcsname{75.2}
\expandafter\def\csname cvn@g1.TPR_default|timbre|C1b+A|calibration\endcsname{211}
\expandafter\def\csname cvd@g1.TPR_default|timbre|C1b+A|calibration\endcsname{300}
\expandafter\def\csname cv@g1.TPR_default|timbre|C1b|appraisal\endcsname{0.847}
\expandafter\def\csname cvlo@g1.TPR_default|timbre|C1b|appraisal\endcsname{81.1}
\expandafter\def\csname cvhi@g1.TPR_default|timbre|C1b|appraisal\endcsname{88.4}
\expandafter\def\csname cvn@g1.TPR_default|timbre|C1b|appraisal\endcsname{254}
\expandafter\def\csname cvd@g1.TPR_default|timbre|C1b|appraisal\endcsname{300}
\expandafter\def\csname cv@g1.TPR_default|timbre|C1b|calibration\endcsname{0.81}
\expandafter\def\csname cvlo@g1.TPR_default|timbre|C1b|calibration\endcsname{77.1}
\expandafter\def\csname cvhi@g1.TPR_default|timbre|C1b|calibration\endcsname{84.6}
\expandafter\def\csname cvn@g1.TPR_default|timbre|C1b|calibration\endcsname{243}
\expandafter\def\csname cvd@g1.TPR_default|timbre|C1b|calibration\endcsname{300}
\expandafter\def\csname cv@g1.TPR_default|timbre|O16|appraisal\endcsname{1}
\expandafter\def\csname cvlo@g1.TPR_default|timbre|O16|appraisal\endcsname{100.0}
\expandafter\def\csname cvhi@g1.TPR_default|timbre|O16|appraisal\endcsname{100.0}
\expandafter\def\csname cvn@g1.TPR_default|timbre|O16|appraisal\endcsname{300}
\expandafter\def\csname cvd@g1.TPR_default|timbre|O16|appraisal\endcsname{300}
\expandafter\def\csname cv@g1.TPR_default|timbre|O16|calibration\endcsname{1}
\expandafter\def\csname cvlo@g1.TPR_default|timbre|O16|calibration\endcsname{100.0}
\expandafter\def\csname cvhi@g1.TPR_default|timbre|O16|calibration\endcsname{100.0}
\expandafter\def\csname cvn@g1.TPR_default|timbre|O16|calibration\endcsname{300}
\expandafter\def\csname cvd@g1.TPR_default|timbre|O16|calibration\endcsname{300}
\expandafter\def\csname cv@g1.TPR_default|timbre|P1+A|appraisal\endcsname{0.947}
\expandafter\def\csname cvlo@g1.TPR_default|timbre|P1+A|appraisal\endcsname{92.0}
\expandafter\def\csname cvhi@g1.TPR_default|timbre|P1+A|appraisal\endcsname{97.0}
\expandafter\def\csname cvn@g1.TPR_default|timbre|P1+A|appraisal\endcsname{284}
\expandafter\def\csname cvd@g1.TPR_default|timbre|P1+A|appraisal\endcsname{300}
\expandafter\def\csname cv@g1.TPR_default|timbre|P1+A|calibration\endcsname{0.963}
\expandafter\def\csname cvlo@g1.TPR_default|timbre|P1+A|calibration\endcsname{94.3}
\expandafter\def\csname cvhi@g1.TPR_default|timbre|P1+A|calibration\endcsname{98.3}
\expandafter\def\csname cvn@g1.TPR_default|timbre|P1+A|calibration\endcsname{289}
\expandafter\def\csname cvd@g1.TPR_default|timbre|P1+A|calibration\endcsname{300}
\expandafter\def\csname cv@g1.TPR_default|timbre|P1|appraisal\endcsname{0.983}
\expandafter\def\csname cvlo@g1.TPR_default|timbre|P1|appraisal\endcsname{97.0}
\expandafter\def\csname cvhi@g1.TPR_default|timbre|P1|appraisal\endcsname{99.7}
\expandafter\def\csname cvn@g1.TPR_default|timbre|P1|appraisal\endcsname{295}
\expandafter\def\csname cvd@g1.TPR_default|timbre|P1|appraisal\endcsname{300}
\expandafter\def\csname cv@g1.TPR_default|timbre|P1|calibration\endcsname{0.983}
\expandafter\def\csname cvlo@g1.TPR_default|timbre|P1|calibration\endcsname{96.4}
\expandafter\def\csname cvhi@g1.TPR_default|timbre|P1|calibration\endcsname{99.7}
\expandafter\def\csname cvn@g1.TPR_default|timbre|P1|calibration\endcsname{295}
\expandafter\def\csname cvd@g1.TPR_default|timbre|P1|calibration\endcsname{300}
\expandafter\def\csname cv@g1.TPR_default|timbre|P2+A|appraisal\endcsname{0.827}
\expandafter\def\csname cvlo@g1.TPR_default|timbre|P2+A|appraisal\endcsname{78.2}
\expandafter\def\csname cvhi@g1.TPR_default|timbre|P2+A|appraisal\endcsname{87.0}
\expandafter\def\csname cvn@g1.TPR_default|timbre|P2+A|appraisal\endcsname{248}
\expandafter\def\csname cvd@g1.TPR_default|timbre|P2+A|appraisal\endcsname{300}
\expandafter\def\csname cv@g1.TPR_default|timbre|P2+A|calibration\endcsname{0.84}
\expandafter\def\csname cvlo@g1.TPR_default|timbre|P2+A|calibration\endcsname{79.4}
\expandafter\def\csname cvhi@g1.TPR_default|timbre|P2+A|calibration\endcsname{88.3}
\expandafter\def\csname cvn@g1.TPR_default|timbre|P2+A|calibration\endcsname{252}
\expandafter\def\csname cvd@g1.TPR_default|timbre|P2+A|calibration\endcsname{300}
\expandafter\def\csname cv@g1.TPR_default|timbre|P2|appraisal\endcsname{0.863}
\expandafter\def\csname cvlo@g1.TPR_default|timbre|P2|appraisal\endcsname{81.7}
\expandafter\def\csname cvhi@g1.TPR_default|timbre|P2|appraisal\endcsname{90.4}
\expandafter\def\csname cvn@g1.TPR_default|timbre|P2|appraisal\endcsname{259}
\expandafter\def\csname cvd@g1.TPR_default|timbre|P2|appraisal\endcsname{300}
\expandafter\def\csname cv@g1.TPR_default|timbre|P2|calibration\endcsname{0.91}
\expandafter\def\csname cvlo@g1.TPR_default|timbre|P2|calibration\endcsname{87.7}
\expandafter\def\csname cvhi@g1.TPR_default|timbre|P2|calibration\endcsname{94.0}
\expandafter\def\csname cvn@g1.TPR_default|timbre|P2|calibration\endcsname{273}
\expandafter\def\csname cvd@g1.TPR_default|timbre|P2|calibration\endcsname{300}
\expandafter\def\csname cv@g1.TPR_default|timbre|P3+A|appraisal\endcsname{0.283}
\expandafter\def\csname cvlo@g1.TPR_default|timbre|P3+A|appraisal\endcsname{22.8}
\expandafter\def\csname cvhi@g1.TPR_default|timbre|P3+A|appraisal\endcsname{33.8}
\expandafter\def\csname cvn@g1.TPR_default|timbre|P3+A|appraisal\endcsname{85}
\expandafter\def\csname cvd@g1.TPR_default|timbre|P3+A|appraisal\endcsname{300}
\expandafter\def\csname cv@g1.TPR_default|timbre|P3+A|calibration\endcsname{0.227}
\expandafter\def\csname cvlo@g1.TPR_default|timbre|P3+A|calibration\endcsname{18.1}
\expandafter\def\csname cvhi@g1.TPR_default|timbre|P3+A|calibration\endcsname{27.1}
\expandafter\def\csname cvn@g1.TPR_default|timbre|P3+A|calibration\endcsname{68}
\expandafter\def\csname cvd@g1.TPR_default|timbre|P3+A|calibration\endcsname{300}
\expandafter\def\csname cv@g1.TPR_default|timbre|P3|appraisal\endcsname{0.36}
\expandafter\def\csname cvlo@g1.TPR_default|timbre|P3|appraisal\endcsname{30.3}
\expandafter\def\csname cvhi@g1.TPR_default|timbre|P3|appraisal\endcsname{41.8}
\expandafter\def\csname cvn@g1.TPR_default|timbre|P3|appraisal\endcsname{108}
\expandafter\def\csname cvd@g1.TPR_default|timbre|P3|appraisal\endcsname{300}
\expandafter\def\csname cv@g1.TPR_default|timbre|P3|calibration\endcsname{0.31}
\expandafter\def\csname cvlo@g1.TPR_default|timbre|P3|calibration\endcsname{25.8}
\expandafter\def\csname cvhi@g1.TPR_default|timbre|P3|calibration\endcsname{36.0}
\expandafter\def\csname cvn@g1.TPR_default|timbre|P3|calibration\endcsname{93}
\expandafter\def\csname cvd@g1.TPR_default|timbre|P3|calibration\endcsname{300}
\expandafter\def\csname cv@g1.TPR_default|timbre|P4a+A|appraisal\endcsname{0.08}
\expandafter\def\csname cvlo@g1.TPR_default|timbre|P4a+A|appraisal\endcsname{5.0}
\expandafter\def\csname cvhi@g1.TPR_default|timbre|P4a+A|appraisal\endcsname{11.6}
\expandafter\def\csname cvn@g1.TPR_default|timbre|P4a+A|appraisal\endcsname{24}
\expandafter\def\csname cvd@g1.TPR_default|timbre|P4a+A|appraisal\endcsname{300}
\expandafter\def\csname cv@g1.TPR_default|timbre|P4a+A|calibration\endcsname{0.04}
\expandafter\def\csname cvlo@g1.TPR_default|timbre|P4a+A|calibration\endcsname{2.0}
\expandafter\def\csname cvhi@g1.TPR_default|timbre|P4a+A|calibration\endcsname{6.0}
\expandafter\def\csname cvn@g1.TPR_default|timbre|P4a+A|calibration\endcsname{12}
\expandafter\def\csname cvd@g1.TPR_default|timbre|P4a+A|calibration\endcsname{300}
\expandafter\def\csname cv@g1.TPR_default|timbre|P4a|appraisal\endcsname{0.0967}
\expandafter\def\csname cvlo@g1.TPR_default|timbre|P4a|appraisal\endcsname{5.8}
\expandafter\def\csname cvhi@g1.TPR_default|timbre|P4a|appraisal\endcsname{14.1}
\expandafter\def\csname cvn@g1.TPR_default|timbre|P4a|appraisal\endcsname{29}
\expandafter\def\csname cvd@g1.TPR_default|timbre|P4a|appraisal\endcsname{300}
\expandafter\def\csname cv@g1.TPR_default|timbre|P4a|calibration\endcsname{0.1}
\expandafter\def\csname cvlo@g1.TPR_default|timbre|P4a|calibration\endcsname{6.7}
\expandafter\def\csname cvhi@g1.TPR_default|timbre|P4a|calibration\endcsname{13.4}
\expandafter\def\csname cvn@g1.TPR_default|timbre|P4a|calibration\endcsname{30}
\expandafter\def\csname cvd@g1.TPR_default|timbre|P4a|calibration\endcsname{300}
\expandafter\def\csname cv@g1.TPR_default|timbre|P5|appraisal\endcsname{0.993}
\expandafter\def\csname cvlo@g1.TPR_default|timbre|P5|appraisal\endcsname{98.3}
\expandafter\def\csname cvhi@g1.TPR_default|timbre|P5|appraisal\endcsname{100.0}
\expandafter\def\csname cvn@g1.TPR_default|timbre|P5|appraisal\endcsname{298}
\expandafter\def\csname cvd@g1.TPR_default|timbre|P5|appraisal\endcsname{300}
\expandafter\def\csname cv@g1.TPR_default|timbre|P5|calibration\endcsname{0.99}
\expandafter\def\csname cvlo@g1.TPR_default|timbre|P5|calibration\endcsname{97.7}
\expandafter\def\csname cvhi@g1.TPR_default|timbre|P5|calibration\endcsname{100.0}
\expandafter\def\csname cvn@g1.TPR_default|timbre|P5|calibration\endcsname{297}
\expandafter\def\csname cvd@g1.TPR_default|timbre|P5|calibration\endcsname{300}
\expandafter\def\csname cv@g1.TPR_default|timbre|R-NT|appraisal\endcsname{0.99}
\expandafter\def\csname cvlo@g1.TPR_default|timbre|R-NT|appraisal\endcsname{97.7}
\expandafter\def\csname cvhi@g1.TPR_default|timbre|R-NT|appraisal\endcsname{100.0}
\expandafter\def\csname cvn@g1.TPR_default|timbre|R-NT|appraisal\endcsname{297}
\expandafter\def\csname cvd@g1.TPR_default|timbre|R-NT|appraisal\endcsname{300}
\expandafter\def\csname cv@g1.TPR_default|timbre|R-NT|calibration\endcsname{0.993}
\expandafter\def\csname cvlo@g1.TPR_default|timbre|R-NT|calibration\endcsname{98.3}
\expandafter\def\csname cvhi@g1.TPR_default|timbre|R-NT|calibration\endcsname{100.0}
\expandafter\def\csname cvn@g1.TPR_default|timbre|R-NT|calibration\endcsname{298}
\expandafter\def\csname cvd@g1.TPR_default|timbre|R-NT|calibration\endcsname{300}
\expandafter\def\csname cv@g1.TPR_default|timbre|clean|appraisal\endcsname{1}
\expandafter\def\csname cvlo@g1.TPR_default|timbre|clean|appraisal\endcsname{100.0}
\expandafter\def\csname cvhi@g1.TPR_default|timbre|clean|appraisal\endcsname{100.0}
\expandafter\def\csname cvn@g1.TPR_default|timbre|clean|appraisal\endcsname{300}
\expandafter\def\csname cvd@g1.TPR_default|timbre|clean|appraisal\endcsname{300}
\expandafter\def\csname cv@g1.TPR_default|timbre|clean|calibration\endcsname{1}
\expandafter\def\csname cvlo@g1.TPR_default|timbre|clean|calibration\endcsname{100.0}
\expandafter\def\csname cvhi@g1.TPR_default|timbre|clean|calibration\endcsname{100.0}
\expandafter\def\csname cvn@g1.TPR_default|timbre|clean|calibration\endcsname{300}
\expandafter\def\csname cvd@g1.TPR_default|timbre|clean|calibration\endcsname{300}
\expandafter\def\csname cv@g1.TPR_default|wavmark|C0+A|appraisal\endcsname{1}
\expandafter\def\csname cvlo@g1.TPR_default|wavmark|C0+A|appraisal\endcsname{100.0}
\expandafter\def\csname cvhi@g1.TPR_default|wavmark|C0+A|appraisal\endcsname{100.0}
\expandafter\def\csname cvn@g1.TPR_default|wavmark|C0+A|appraisal\endcsname{300}
\expandafter\def\csname cvd@g1.TPR_default|wavmark|C0+A|appraisal\endcsname{300}
\expandafter\def\csname cv@g1.TPR_default|wavmark|C0+A|calibration\endcsname{1}
\expandafter\def\csname cvlo@g1.TPR_default|wavmark|C0+A|calibration\endcsname{100.0}
\expandafter\def\csname cvhi@g1.TPR_default|wavmark|C0+A|calibration\endcsname{100.0}
\expandafter\def\csname cvn@g1.TPR_default|wavmark|C0+A|calibration\endcsname{300}
\expandafter\def\csname cvd@g1.TPR_default|wavmark|C0+A|calibration\endcsname{300}
\expandafter\def\csname cv@g1.TPR_default|wavmark|C0|appraisal\endcsname{1}
\expandafter\def\csname cvlo@g1.TPR_default|wavmark|C0|appraisal\endcsname{100.0}
\expandafter\def\csname cvhi@g1.TPR_default|wavmark|C0|appraisal\endcsname{100.0}
\expandafter\def\csname cvn@g1.TPR_default|wavmark|C0|appraisal\endcsname{300}
\expandafter\def\csname cvd@g1.TPR_default|wavmark|C0|appraisal\endcsname{300}
\expandafter\def\csname cv@g1.TPR_default|wavmark|C0|calibration\endcsname{1}
\expandafter\def\csname cvlo@g1.TPR_default|wavmark|C0|calibration\endcsname{100.0}
\expandafter\def\csname cvhi@g1.TPR_default|wavmark|C0|calibration\endcsname{100.0}
\expandafter\def\csname cvn@g1.TPR_default|wavmark|C0|calibration\endcsname{300}
\expandafter\def\csname cvd@g1.TPR_default|wavmark|C0|calibration\endcsname{300}
\expandafter\def\csname cv@g1.TPR_default|wavmark|C1a|appraisal\endcsname{1}
\expandafter\def\csname cvlo@g1.TPR_default|wavmark|C1a|appraisal\endcsname{100.0}
\expandafter\def\csname cvhi@g1.TPR_default|wavmark|C1a|appraisal\endcsname{100.0}
\expandafter\def\csname cvn@g1.TPR_default|wavmark|C1a|appraisal\endcsname{300}
\expandafter\def\csname cvd@g1.TPR_default|wavmark|C1a|appraisal\endcsname{300}
\expandafter\def\csname cv@g1.TPR_default|wavmark|C1a|calibration\endcsname{1}
\expandafter\def\csname cvlo@g1.TPR_default|wavmark|C1a|calibration\endcsname{100.0}
\expandafter\def\csname cvhi@g1.TPR_default|wavmark|C1a|calibration\endcsname{100.0}
\expandafter\def\csname cvn@g1.TPR_default|wavmark|C1a|calibration\endcsname{300}
\expandafter\def\csname cvd@g1.TPR_default|wavmark|C1a|calibration\endcsname{300}
\expandafter\def\csname cv@g1.TPR_default|wavmark|C1b+A|appraisal\endcsname{0.813}
\expandafter\def\csname cvlo@g1.TPR_default|wavmark|C1b+A|appraisal\endcsname{76.1}
\expandafter\def\csname cvhi@g1.TPR_default|wavmark|C1b+A|appraisal\endcsname{86.2}
\expandafter\def\csname cvn@g1.TPR_default|wavmark|C1b+A|appraisal\endcsname{244}
\expandafter\def\csname cvd@g1.TPR_default|wavmark|C1b+A|appraisal\endcsname{300}
\expandafter\def\csname cv@g1.TPR_default|wavmark|C1b+A|calibration\endcsname{0.797}
\expandafter\def\csname cvlo@g1.TPR_default|wavmark|C1b+A|calibration\endcsname{74.4}
\expandafter\def\csname cvhi@g1.TPR_default|wavmark|C1b+A|calibration\endcsname{84.9}
\expandafter\def\csname cvn@g1.TPR_default|wavmark|C1b+A|calibration\endcsname{239}
\expandafter\def\csname cvd@g1.TPR_default|wavmark|C1b+A|calibration\endcsname{300}
\expandafter\def\csname cv@g1.TPR_default|wavmark|C1b|appraisal\endcsname{0.98}
\expandafter\def\csname cvlo@g1.TPR_default|wavmark|C1b|appraisal\endcsname{95.6}
\expandafter\def\csname cvhi@g1.TPR_default|wavmark|C1b|appraisal\endcsname{99.7}
\expandafter\def\csname cvn@g1.TPR_default|wavmark|C1b|appraisal\endcsname{294}
\expandafter\def\csname cvd@g1.TPR_default|wavmark|C1b|appraisal\endcsname{300}
\expandafter\def\csname cv@g1.TPR_default|wavmark|C1b|calibration\endcsname{0.987}
\expandafter\def\csname cvlo@g1.TPR_default|wavmark|C1b|calibration\endcsname{96.3}
\expandafter\def\csname cvhi@g1.TPR_default|wavmark|C1b|calibration\endcsname{100.0}
\expandafter\def\csname cvn@g1.TPR_default|wavmark|C1b|calibration\endcsname{296}
\expandafter\def\csname cvd@g1.TPR_default|wavmark|C1b|calibration\endcsname{300}
\expandafter\def\csname cv@g1.TPR_default|wavmark|O16|appraisal\endcsname{0.883}
\expandafter\def\csname cvlo@g1.TPR_default|wavmark|O16|appraisal\endcsname{84.6}
\expandafter\def\csname cvhi@g1.TPR_default|wavmark|O16|appraisal\endcsname{92.2}
\expandafter\def\csname cvn@g1.TPR_default|wavmark|O16|appraisal\endcsname{265}
\expandafter\def\csname cvd@g1.TPR_default|wavmark|O16|appraisal\endcsname{300}
\expandafter\def\csname cv@g1.TPR_default|wavmark|O16|calibration\endcsname{0.907}
\expandafter\def\csname cvlo@g1.TPR_default|wavmark|O16|calibration\endcsname{86.8}
\expandafter\def\csname cvhi@g1.TPR_default|wavmark|O16|calibration\endcsname{94.1}
\expandafter\def\csname cvn@g1.TPR_default|wavmark|O16|calibration\endcsname{272}
\expandafter\def\csname cvd@g1.TPR_default|wavmark|O16|calibration\endcsname{300}
\expandafter\def\csname cv@g1.TPR_default|wavmark|P1+A|appraisal\endcsname{0.0033}
\expandafter\def\csname cvlo@g1.TPR_default|wavmark|P1+A|appraisal\endcsname{0.0}
\expandafter\def\csname cvhi@g1.TPR_default|wavmark|P1+A|appraisal\endcsname{1.0}
\expandafter\def\csname cvn@g1.TPR_default|wavmark|P1+A|appraisal\endcsname{1}
\expandafter\def\csname cvd@g1.TPR_default|wavmark|P1+A|appraisal\endcsname{300}
\expandafter\def\csname cv@g1.TPR_default|wavmark|P1+A|calibration\endcsname{0.0033}
\expandafter\def\csname cvlo@g1.TPR_default|wavmark|P1+A|calibration\endcsname{0.0}
\expandafter\def\csname cvhi@g1.TPR_default|wavmark|P1+A|calibration\endcsname{1.0}
\expandafter\def\csname cvn@g1.TPR_default|wavmark|P1+A|calibration\endcsname{1}
\expandafter\def\csname cvd@g1.TPR_default|wavmark|P1+A|calibration\endcsname{300}
\expandafter\def\csname cv@g1.TPR_default|wavmark|P1|appraisal\endcsname{0.09}
\expandafter\def\csname cvlo@g1.TPR_default|wavmark|P1|appraisal\endcsname{6.0}
\expandafter\def\csname cvhi@g1.TPR_default|wavmark|P1|appraisal\endcsname{12.1}
\expandafter\def\csname cvn@g1.TPR_default|wavmark|P1|appraisal\endcsname{27}
\expandafter\def\csname cvd@g1.TPR_default|wavmark|P1|appraisal\endcsname{300}
\expandafter\def\csname cv@g1.TPR_default|wavmark|P1|calibration\endcsname{0.1}
\expandafter\def\csname cvlo@g1.TPR_default|wavmark|P1|calibration\endcsname{6.4}
\expandafter\def\csname cvhi@g1.TPR_default|wavmark|P1|calibration\endcsname{13.9}
\expandafter\def\csname cvn@g1.TPR_default|wavmark|P1|calibration\endcsname{30}
\expandafter\def\csname cvd@g1.TPR_default|wavmark|P1|calibration\endcsname{300}
\expandafter\def\csname cv@g1.TPR_default|wavmark|P2+A|appraisal\endcsname{0}
\expandafter\def\csname cvlo@g1.TPR_default|wavmark|P2+A|appraisal\endcsname{0.0}
\expandafter\def\csname cvhi@g1.TPR_default|wavmark|P2+A|appraisal\endcsname{0.0}
\expandafter\def\csname cvn@g1.TPR_default|wavmark|P2+A|appraisal\endcsname{0}
\expandafter\def\csname cvd@g1.TPR_default|wavmark|P2+A|appraisal\endcsname{300}
\expandafter\def\csname cv@g1.TPR_default|wavmark|P2+A|calibration\endcsname{0}
\expandafter\def\csname cvlo@g1.TPR_default|wavmark|P2+A|calibration\endcsname{0.0}
\expandafter\def\csname cvhi@g1.TPR_default|wavmark|P2+A|calibration\endcsname{0.0}
\expandafter\def\csname cvn@g1.TPR_default|wavmark|P2+A|calibration\endcsname{0}
\expandafter\def\csname cvd@g1.TPR_default|wavmark|P2+A|calibration\endcsname{300}
\expandafter\def\csname cv@g1.TPR_default|wavmark|P2|appraisal\endcsname{0.03}
\expandafter\def\csname cvlo@g1.TPR_default|wavmark|P2|appraisal\endcsname{1.3}
\expandafter\def\csname cvhi@g1.TPR_default|wavmark|P2|appraisal\endcsname{5.0}
\expandafter\def\csname cvn@g1.TPR_default|wavmark|P2|appraisal\endcsname{9}
\expandafter\def\csname cvd@g1.TPR_default|wavmark|P2|appraisal\endcsname{300}
\expandafter\def\csname cv@g1.TPR_default|wavmark|P2|calibration\endcsname{0.01}
\expandafter\def\csname cvlo@g1.TPR_default|wavmark|P2|calibration\endcsname{0.0}
\expandafter\def\csname cvhi@g1.TPR_default|wavmark|P2|calibration\endcsname{2.3}
\expandafter\def\csname cvn@g1.TPR_default|wavmark|P2|calibration\endcsname{3}
\expandafter\def\csname cvd@g1.TPR_default|wavmark|P2|calibration\endcsname{300}
\expandafter\def\csname cv@g1.TPR_default|wavmark|P3+A|appraisal\endcsname{0}
\expandafter\def\csname cvlo@g1.TPR_default|wavmark|P3+A|appraisal\endcsname{0.0}
\expandafter\def\csname cvhi@g1.TPR_default|wavmark|P3+A|appraisal\endcsname{0.0}
\expandafter\def\csname cvn@g1.TPR_default|wavmark|P3+A|appraisal\endcsname{0}
\expandafter\def\csname cvd@g1.TPR_default|wavmark|P3+A|appraisal\endcsname{300}
\expandafter\def\csname cv@g1.TPR_default|wavmark|P3+A|calibration\endcsname{0}
\expandafter\def\csname cvlo@g1.TPR_default|wavmark|P3+A|calibration\endcsname{0.0}
\expandafter\def\csname cvhi@g1.TPR_default|wavmark|P3+A|calibration\endcsname{0.0}
\expandafter\def\csname cvn@g1.TPR_default|wavmark|P3+A|calibration\endcsname{0}
\expandafter\def\csname cvd@g1.TPR_default|wavmark|P3+A|calibration\endcsname{300}
\expandafter\def\csname cv@g1.TPR_default|wavmark|P3|appraisal\endcsname{0.01}
\expandafter\def\csname cvlo@g1.TPR_default|wavmark|P3|appraisal\endcsname{0.0}
\expandafter\def\csname cvhi@g1.TPR_default|wavmark|P3|appraisal\endcsname{2.3}
\expandafter\def\csname cvn@g1.TPR_default|wavmark|P3|appraisal\endcsname{3}
\expandafter\def\csname cvd@g1.TPR_default|wavmark|P3|appraisal\endcsname{300}
\expandafter\def\csname cv@g1.TPR_default|wavmark|P3|calibration\endcsname{0}
\expandafter\def\csname cvlo@g1.TPR_default|wavmark|P3|calibration\endcsname{0.0}
\expandafter\def\csname cvhi@g1.TPR_default|wavmark|P3|calibration\endcsname{0.0}
\expandafter\def\csname cvn@g1.TPR_default|wavmark|P3|calibration\endcsname{0}
\expandafter\def\csname cvd@g1.TPR_default|wavmark|P3|calibration\endcsname{300}
\expandafter\def\csname cv@g1.TPR_default|wavmark|P4a+A|appraisal\endcsname{0}
\expandafter\def\csname cvlo@g1.TPR_default|wavmark|P4a+A|appraisal\endcsname{0.0}
\expandafter\def\csname cvhi@g1.TPR_default|wavmark|P4a+A|appraisal\endcsname{0.0}
\expandafter\def\csname cvn@g1.TPR_default|wavmark|P4a+A|appraisal\endcsname{0}
\expandafter\def\csname cvd@g1.TPR_default|wavmark|P4a+A|appraisal\endcsname{300}
\expandafter\def\csname cv@g1.TPR_default|wavmark|P4a+A|calibration\endcsname{0}
\expandafter\def\csname cvlo@g1.TPR_default|wavmark|P4a+A|calibration\endcsname{0.0}
\expandafter\def\csname cvhi@g1.TPR_default|wavmark|P4a+A|calibration\endcsname{0.0}
\expandafter\def\csname cvn@g1.TPR_default|wavmark|P4a+A|calibration\endcsname{0}
\expandafter\def\csname cvd@g1.TPR_default|wavmark|P4a+A|calibration\endcsname{300}
\expandafter\def\csname cv@g1.TPR_default|wavmark|P4a|appraisal\endcsname{0}
\expandafter\def\csname cvlo@g1.TPR_default|wavmark|P4a|appraisal\endcsname{0.0}
\expandafter\def\csname cvhi@g1.TPR_default|wavmark|P4a|appraisal\endcsname{0.0}
\expandafter\def\csname cvn@g1.TPR_default|wavmark|P4a|appraisal\endcsname{0}
\expandafter\def\csname cvd@g1.TPR_default|wavmark|P4a|appraisal\endcsname{300}
\expandafter\def\csname cv@g1.TPR_default|wavmark|P4a|calibration\endcsname{0}
\expandafter\def\csname cvlo@g1.TPR_default|wavmark|P4a|calibration\endcsname{0.0}
\expandafter\def\csname cvhi@g1.TPR_default|wavmark|P4a|calibration\endcsname{0.0}
\expandafter\def\csname cvn@g1.TPR_default|wavmark|P4a|calibration\endcsname{0}
\expandafter\def\csname cvd@g1.TPR_default|wavmark|P4a|calibration\endcsname{300}
\expandafter\def\csname cv@g1.TPR_default|wavmark|P5|appraisal\endcsname{0.27}
\expandafter\def\csname cvlo@g1.TPR_default|wavmark|P5|appraisal\endcsname{21.5}
\expandafter\def\csname cvhi@g1.TPR_default|wavmark|P5|appraisal\endcsname{32.5}
\expandafter\def\csname cvn@g1.TPR_default|wavmark|P5|appraisal\endcsname{81}
\expandafter\def\csname cvd@g1.TPR_default|wavmark|P5|appraisal\endcsname{300}
\expandafter\def\csname cv@g1.TPR_default|wavmark|P5|calibration\endcsname{0.303}
\expandafter\def\csname cvlo@g1.TPR_default|wavmark|P5|calibration\endcsname{24.8}
\expandafter\def\csname cvhi@g1.TPR_default|wavmark|P5|calibration\endcsname{36.2}
\expandafter\def\csname cvn@g1.TPR_default|wavmark|P5|calibration\endcsname{91}
\expandafter\def\csname cvd@g1.TPR_default|wavmark|P5|calibration\endcsname{300}
\expandafter\def\csname cv@g1.TPR_default|wavmark|R-NT|appraisal\endcsname{0.44}
\expandafter\def\csname cvlo@g1.TPR_default|wavmark|R-NT|appraisal\endcsname{37.5}
\expandafter\def\csname cvhi@g1.TPR_default|wavmark|R-NT|appraisal\endcsname{50.3}
\expandafter\def\csname cvn@g1.TPR_default|wavmark|R-NT|appraisal\endcsname{132}
\expandafter\def\csname cvd@g1.TPR_default|wavmark|R-NT|appraisal\endcsname{300}
\expandafter\def\csname cv@g1.TPR_default|wavmark|R-NT|calibration\endcsname{0.537}
\expandafter\def\csname cvlo@g1.TPR_default|wavmark|R-NT|calibration\endcsname{47.3}
\expandafter\def\csname cvhi@g1.TPR_default|wavmark|R-NT|calibration\endcsname{59.9}
\expandafter\def\csname cvn@g1.TPR_default|wavmark|R-NT|calibration\endcsname{161}
\expandafter\def\csname cvd@g1.TPR_default|wavmark|R-NT|calibration\endcsname{300}
\expandafter\def\csname cv@g1.TPR_default|wavmark|clean|appraisal\endcsname{1}
\expandafter\def\csname cvlo@g1.TPR_default|wavmark|clean|appraisal\endcsname{100.0}
\expandafter\def\csname cvhi@g1.TPR_default|wavmark|clean|appraisal\endcsname{100.0}
\expandafter\def\csname cvn@g1.TPR_default|wavmark|clean|appraisal\endcsname{300}
\expandafter\def\csname cvd@g1.TPR_default|wavmark|clean|appraisal\endcsname{300}
\expandafter\def\csname cv@g1.TPR_default|wavmark|clean|calibration\endcsname{1}
\expandafter\def\csname cvlo@g1.TPR_default|wavmark|clean|calibration\endcsname{100.0}
\expandafter\def\csname cvhi@g1.TPR_default|wavmark|clean|calibration\endcsname{100.0}
\expandafter\def\csname cvn@g1.TPR_default|wavmark|clean|calibration\endcsname{300}
\expandafter\def\csname cvd@g1.TPR_default|wavmark|clean|calibration\endcsname{300}
\expandafter\def\csname cv@g1.drop|audioseal_base|P1\endcsname{96.7}
\expandafter\def\csname cvlo@g1.drop|audioseal_base|P1\endcsname{94.7}
\expandafter\def\csname cvhi@g1.drop|audioseal_base|P1\endcsname{98.4}
\expandafter\def\csname cvd@g1.drop|audioseal_base|P1\endcsname{300}
\expandafter\def\csname cv@g1.drop|audioseal_base|P2\endcsname{56.7}
\expandafter\def\csname cvlo@g1.drop|audioseal_base|P2\endcsname{49.2}
\expandafter\def\csname cvhi@g1.drop|audioseal_base|P2\endcsname{64.0}
\expandafter\def\csname cvd@g1.drop|audioseal_base|P2\endcsname{300}
\expandafter\def\csname cv@g1.drop|audioseal_base|P3\endcsname{96.0}
\expandafter\def\csname cvlo@g1.drop|audioseal_base|P3\endcsname{93.4}
\expandafter\def\csname cvhi@g1.drop|audioseal_base|P3\endcsname{98.3}
\expandafter\def\csname cvd@g1.drop|audioseal_base|P3\endcsname{300}
\expandafter\def\csname cv@g1.drop|audioseal_base|P4a\endcsname{100.0}
\expandafter\def\csname cvlo@g1.drop|audioseal_base|P4a\endcsname{100.0}
\expandafter\def\csname cvhi@g1.drop|audioseal_base|P4a\endcsname{100.0}
\expandafter\def\csname cvd@g1.drop|audioseal_base|P4a\endcsname{300}
\expandafter\def\csname cv@g1.drop|audioseal_streaming|P1\endcsname{100.0}
\expandafter\def\csname cvlo@g1.drop|audioseal_streaming|P1\endcsname{100.0}
\expandafter\def\csname cvhi@g1.drop|audioseal_streaming|P1\endcsname{100.0}
\expandafter\def\csname cvd@g1.drop|audioseal_streaming|P1\endcsname{300}
\expandafter\def\csname cv@g1.drop|audioseal_streaming|P2\endcsname{7.0}
\expandafter\def\csname cvlo@g1.drop|audioseal_streaming|P2\endcsname{3.3}
\expandafter\def\csname cvhi@g1.drop|audioseal_streaming|P2\endcsname{10.9}
\expandafter\def\csname cvd@g1.drop|audioseal_streaming|P2\endcsname{300}
\expandafter\def\csname cv@g1.drop|audioseal_streaming|P3\endcsname{0.0}
\expandafter\def\csname cvlo@g1.drop|audioseal_streaming|P3\endcsname{0.0}
\expandafter\def\csname cvhi@g1.drop|audioseal_streaming|P3\endcsname{0.0}
\expandafter\def\csname cvd@g1.drop|audioseal_streaming|P3\endcsname{300}
\expandafter\def\csname cv@g1.drop|audioseal_streaming|P4a\endcsname{0.0}
\expandafter\def\csname cvlo@g1.drop|audioseal_streaming|P4a\endcsname{0.0}
\expandafter\def\csname cvhi@g1.drop|audioseal_streaming|P4a\endcsname{0.0}
\expandafter\def\csname cvd@g1.drop|audioseal_streaming|P4a\endcsname{300}
\expandafter\def\csname cv@g1.drop|aware|P1\endcsname{18.0}
\expandafter\def\csname cvlo@g1.drop|aware|P1\endcsname{13.8}
\expandafter\def\csname cvhi@g1.drop|aware|P1\endcsname{22.3}
\expandafter\def\csname cvd@g1.drop|aware|P1\endcsname{300}
\expandafter\def\csname cv@g1.drop|aware|P2\endcsname{20.0}
\expandafter\def\csname cvlo@g1.drop|aware|P2\endcsname{14.8}
\expandafter\def\csname cvhi@g1.drop|aware|P2\endcsname{25.1}
\expandafter\def\csname cvd@g1.drop|aware|P2\endcsname{300}
\expandafter\def\csname cv@g1.drop|aware|P3\endcsname{25.0}
\expandafter\def\csname cvlo@g1.drop|aware|P3\endcsname{19.7}
\expandafter\def\csname cvhi@g1.drop|aware|P3\endcsname{30.9}
\expandafter\def\csname cvd@g1.drop|aware|P3\endcsname{300}
\expandafter\def\csname cv@g1.drop|aware|P4a\endcsname{80.0}
\expandafter\def\csname cvlo@g1.drop|aware|P4a\endcsname{74.3}
\expandafter\def\csname cvhi@g1.drop|aware|P4a\endcsname{85.7}
\expandafter\def\csname cvd@g1.drop|aware|P4a\endcsname{300}
\expandafter\def\csname cv@g1.drop|craw|P1\endcsname{0.0}
\expandafter\def\csname cvlo@g1.drop|craw|P1\endcsname{0.0}
\expandafter\def\csname cvhi@g1.drop|craw|P1\endcsname{0.0}
\expandafter\def\csname cvd@g1.drop|craw|P1\endcsname{300}
\expandafter\def\csname cv@g1.drop|craw|P2\endcsname{0.0}
\expandafter\def\csname cvlo@g1.drop|craw|P2\endcsname{0.0}
\expandafter\def\csname cvhi@g1.drop|craw|P2\endcsname{0.0}
\expandafter\def\csname cvd@g1.drop|craw|P2\endcsname{300}
\expandafter\def\csname cv@g1.drop|craw|P3\endcsname{0.7}
\expandafter\def\csname cvlo@g1.drop|craw|P3\endcsname{0.0}
\expandafter\def\csname cvhi@g1.drop|craw|P3\endcsname{1.7}
\expandafter\def\csname cvd@g1.drop|craw|P3\endcsname{300}
\expandafter\def\csname cv@g1.drop|craw|P4a\endcsname{2.0}
\expandafter\def\csname cvlo@g1.drop|craw|P4a\endcsname{0.7}
\expandafter\def\csname cvhi@g1.drop|craw|P4a\endcsname{3.7}
\expandafter\def\csname cvd@g1.drop|craw|P4a\endcsname{300}
\expandafter\def\csname cv@g1.drop|perth|P1\endcsname{4.3}
\expandafter\def\csname cvlo@g1.drop|perth|P1\endcsname{2.0}
\expandafter\def\csname cvhi@g1.drop|perth|P1\endcsname{7.0}
\expandafter\def\csname cvd@g1.drop|perth|P1\endcsname{300}
\expandafter\def\csname cv@g1.drop|perth|P2\endcsname{7.3}
\expandafter\def\csname cvlo@g1.drop|perth|P2\endcsname{4.3}
\expandafter\def\csname cvhi@g1.drop|perth|P2\endcsname{10.6}
\expandafter\def\csname cvd@g1.drop|perth|P2\endcsname{300}
\expandafter\def\csname cv@g1.drop|perth|P3\endcsname{16.3}
\expandafter\def\csname cvlo@g1.drop|perth|P3\endcsname{10.6}
\expandafter\def\csname cvhi@g1.drop|perth|P3\endcsname{22.9}
\expandafter\def\csname cvd@g1.drop|perth|P3\endcsname{300}
\expandafter\def\csname cv@g1.drop|perth|P4a\endcsname{62.7}
\expandafter\def\csname cvlo@g1.drop|perth|P4a\endcsname{53.9}
\expandafter\def\csname cvhi@g1.drop|perth|P4a\endcsname{71.5}
\expandafter\def\csname cvd@g1.drop|perth|P4a\endcsname{300}
\expandafter\def\csname cv@g1.drop|timbre|P1\endcsname{1.7}
\expandafter\def\csname cvlo@g1.drop|timbre|P1\endcsname{0.3}
\expandafter\def\csname cvhi@g1.drop|timbre|P1\endcsname{3.0}
\expandafter\def\csname cvd@g1.drop|timbre|P1\endcsname{300}
\expandafter\def\csname cv@g1.drop|timbre|P2\endcsname{13.7}
\expandafter\def\csname cvlo@g1.drop|timbre|P2\endcsname{9.6}
\expandafter\def\csname cvhi@g1.drop|timbre|P2\endcsname{18.3}
\expandafter\def\csname cvd@g1.drop|timbre|P2\endcsname{300}
\expandafter\def\csname cv@g1.drop|timbre|P3\endcsname{48.7}
\expandafter\def\csname cvlo@g1.drop|timbre|P3\endcsname{43.5}
\expandafter\def\csname cvhi@g1.drop|timbre|P3\endcsname{53.7}
\expandafter\def\csname cvd@g1.drop|timbre|P3\endcsname{300}
\expandafter\def\csname cv@g1.drop|timbre|P4a\endcsname{75.0}
\expandafter\def\csname cvlo@g1.drop|timbre|P4a\endcsname{70.2}
\expandafter\def\csname cvhi@g1.drop|timbre|P4a\endcsname{79.4}
\expandafter\def\csname cvd@g1.drop|timbre|P4a\endcsname{300}
\expandafter\def\csname cv@g1.drop|wavmark|P1\endcsname{91.0}
\expandafter\def\csname cvlo@g1.drop|wavmark|P1\endcsname{87.9}
\expandafter\def\csname cvhi@g1.drop|wavmark|P1\endcsname{94.0}
\expandafter\def\csname cvd@g1.drop|wavmark|P1\endcsname{300}
\expandafter\def\csname cv@g1.drop|wavmark|P2\endcsname{97.0}
\expandafter\def\csname cvlo@g1.drop|wavmark|P2\endcsname{95.0}
\expandafter\def\csname cvhi@g1.drop|wavmark|P2\endcsname{98.7}
\expandafter\def\csname cvd@g1.drop|wavmark|P2\endcsname{300}
\expandafter\def\csname cv@g1.drop|wavmark|P3\endcsname{97.0}
\expandafter\def\csname cvlo@g1.drop|wavmark|P3\endcsname{94.3}
\expandafter\def\csname cvhi@g1.drop|wavmark|P3\endcsname{99.0}
\expandafter\def\csname cvd@g1.drop|wavmark|P3\endcsname{300}
\expandafter\def\csname cv@g1.drop|wavmark|P4a\endcsname{98.0}
\expandafter\def\csname cvlo@g1.drop|wavmark|P4a\endcsname{95.6}
\expandafter\def\csname cvhi@g1.drop|wavmark|P4a\endcsname{99.7}
\expandafter\def\csname cvd@g1.drop|wavmark|P4a\endcsname{300}
\expandafter\def\csname cv@g1.outcome\endcsname{A}
\expandafter\def\csname cv@g1.quality_NI|audioseal_base\endcsname{True}
\expandafter\def\csname cv@g1.quality_NI|audioseal_base_a0.5\endcsname{True}
\expandafter\def\csname cv@g1.quality_NI|audioseal_streaming\endcsname{False}
\expandafter\def\csname cv@g1.quality_NI|audioseal_streaming_a0.5\endcsname{True}
\expandafter\def\csname cv@g1.quality_NI|aware\endcsname{False}
\expandafter\def\csname cv@g1.quality_NI|aware_tol3\endcsname{False}
\expandafter\def\csname cv@g1.quality_NI|aware_tol9\endcsname{True}
\expandafter\def\csname cv@g1.quality_NI|craw\endcsname{False}
\expandafter\def\csname cv@g1.quality_NI|craw_tp30\endcsname{False}
\expandafter\def\csname cv@g1.quality_NI|craw_tp50\endcsname{False}
\expandafter\def\csname cv@g1.quality_NI|perth\endcsname{True}
\expandafter\def\csname cv@g1.quality_NI|timbre\endcsname{False}
\expandafter\def\csname cv@g1.quality_NI|wavmark\endcsname{False}
\expandafter\def\csname cv@g1.quality_median|audioseal_base_a0.5|appraisal|pesq_wb\endcsname{4.56}
\expandafter\def\csname cvd@g1.quality_median|audioseal_base_a0.5|appraisal|pesq_wb\endcsname{300}
\expandafter\def\csname cv@g1.quality_median|audioseal_base_a0.5|appraisal|stoi\endcsname{0.999}
\expandafter\def\csname cvd@g1.quality_median|audioseal_base_a0.5|appraisal|stoi\endcsname{300}
\expandafter\def\csname cv@g1.quality_median|audioseal_base_a0.5|appraisal|utmos\endcsname{3.97}
\expandafter\def\csname cvd@g1.quality_median|audioseal_base_a0.5|appraisal|utmos\endcsname{300}
\expandafter\def\csname cv@g1.quality_median|audioseal_base_a0.5|appraisal|visqol\endcsname{4.53}
\expandafter\def\csname cvd@g1.quality_median|audioseal_base_a0.5|appraisal|visqol\endcsname{300}
\expandafter\def\csname cv@g1.quality_median|audioseal_base_a0.5|calibration|pesq_wb\endcsname{4.56}
\expandafter\def\csname cvd@g1.quality_median|audioseal_base_a0.5|calibration|pesq_wb\endcsname{300}
\expandafter\def\csname cv@g1.quality_median|audioseal_base_a0.5|calibration|stoi\endcsname{1.000}
\expandafter\def\csname cvd@g1.quality_median|audioseal_base_a0.5|calibration|stoi\endcsname{300}
\expandafter\def\csname cv@g1.quality_median|audioseal_base_a0.5|calibration|utmos\endcsname{4.00}
\expandafter\def\csname cvd@g1.quality_median|audioseal_base_a0.5|calibration|utmos\endcsname{300}
\expandafter\def\csname cv@g1.quality_median|audioseal_base_a0.5|calibration|visqol\endcsname{4.52}
\expandafter\def\csname cvd@g1.quality_median|audioseal_base_a0.5|calibration|visqol\endcsname{300}
\expandafter\def\csname cv@g1.quality_median|audioseal_base|appraisal|pesq_wb\endcsname{4.42}
\expandafter\def\csname cvd@g1.quality_median|audioseal_base|appraisal|pesq_wb\endcsname{300}
\expandafter\def\csname cv@g1.quality_median|audioseal_base|appraisal|stoi\endcsname{0.998}
\expandafter\def\csname cvd@g1.quality_median|audioseal_base|appraisal|stoi\endcsname{300}
\expandafter\def\csname cv@g1.quality_median|audioseal_base|appraisal|utmos\endcsname{3.95}
\expandafter\def\csname cvd@g1.quality_median|audioseal_base|appraisal|utmos\endcsname{300}
\expandafter\def\csname cv@g1.quality_median|audioseal_base|appraisal|visqol\endcsname{4.36}
\expandafter\def\csname cvd@g1.quality_median|audioseal_base|appraisal|visqol\endcsname{300}
\expandafter\def\csname cv@g1.quality_median|audioseal_base|calibration|pesq_wb\endcsname{4.41}
\expandafter\def\csname cvd@g1.quality_median|audioseal_base|calibration|pesq_wb\endcsname{300}
\expandafter\def\csname cv@g1.quality_median|audioseal_base|calibration|stoi\endcsname{0.998}
\expandafter\def\csname cvd@g1.quality_median|audioseal_base|calibration|stoi\endcsname{300}
\expandafter\def\csname cv@g1.quality_median|audioseal_base|calibration|utmos\endcsname{3.97}
\expandafter\def\csname cvd@g1.quality_median|audioseal_base|calibration|utmos\endcsname{300}
\expandafter\def\csname cv@g1.quality_median|audioseal_base|calibration|visqol\endcsname{4.33}
\expandafter\def\csname cvd@g1.quality_median|audioseal_base|calibration|visqol\endcsname{300}
\expandafter\def\csname cv@g1.quality_median|audioseal_streaming_a0.5|appraisal|pesq_wb\endcsname{4.54}
\expandafter\def\csname cvd@g1.quality_median|audioseal_streaming_a0.5|appraisal|pesq_wb\endcsname{300}
\expandafter\def\csname cv@g1.quality_median|audioseal_streaming_a0.5|appraisal|stoi\endcsname{1.000}
\expandafter\def\csname cvd@g1.quality_median|audioseal_streaming_a0.5|appraisal|stoi\endcsname{300}
\expandafter\def\csname cv@g1.quality_median|audioseal_streaming_a0.5|appraisal|utmos\endcsname{3.93}
\expandafter\def\csname cvd@g1.quality_median|audioseal_streaming_a0.5|appraisal|utmos\endcsname{300}
\expandafter\def\csname cv@g1.quality_median|audioseal_streaming_a0.5|appraisal|visqol\endcsname{4.33}
\expandafter\def\csname cvd@g1.quality_median|audioseal_streaming_a0.5|appraisal|visqol\endcsname{300}
\expandafter\def\csname cv@g1.quality_median|audioseal_streaming_a0.5|calibration|pesq_wb\endcsname{4.52}
\expandafter\def\csname cvd@g1.quality_median|audioseal_streaming_a0.5|calibration|pesq_wb\endcsname{300}
\expandafter\def\csname cv@g1.quality_median|audioseal_streaming_a0.5|calibration|stoi\endcsname{1.000}
\expandafter\def\csname cvd@g1.quality_median|audioseal_streaming_a0.5|calibration|stoi\endcsname{300}
\expandafter\def\csname cv@g1.quality_median|audioseal_streaming_a0.5|calibration|utmos\endcsname{3.96}
\expandafter\def\csname cvd@g1.quality_median|audioseal_streaming_a0.5|calibration|utmos\endcsname{300}
\expandafter\def\csname cv@g1.quality_median|audioseal_streaming_a0.5|calibration|visqol\endcsname{4.28}
\expandafter\def\csname cvd@g1.quality_median|audioseal_streaming_a0.5|calibration|visqol\endcsname{300}
\expandafter\def\csname cv@g1.quality_median|audioseal_streaming|appraisal|pesq_wb\endcsname{4.37}
\expandafter\def\csname cvd@g1.quality_median|audioseal_streaming|appraisal|pesq_wb\endcsname{300}
\expandafter\def\csname cv@g1.quality_median|audioseal_streaming|appraisal|stoi\endcsname{1.000}
\expandafter\def\csname cvd@g1.quality_median|audioseal_streaming|appraisal|stoi\endcsname{300}
\expandafter\def\csname cv@g1.quality_median|audioseal_streaming|appraisal|utmos\endcsname{3.88}
\expandafter\def\csname cvd@g1.quality_median|audioseal_streaming|appraisal|utmos\endcsname{300}
\expandafter\def\csname cv@g1.quality_median|audioseal_streaming|appraisal|visqol\endcsname{3.80}
\expandafter\def\csname cvd@g1.quality_median|audioseal_streaming|appraisal|visqol\endcsname{300}
\expandafter\def\csname cv@g1.quality_median|audioseal_streaming|calibration|pesq_wb\endcsname{4.33}
\expandafter\def\csname cvd@g1.quality_median|audioseal_streaming|calibration|pesq_wb\endcsname{300}
\expandafter\def\csname cv@g1.quality_median|audioseal_streaming|calibration|stoi\endcsname{1.000}
\expandafter\def\csname cvd@g1.quality_median|audioseal_streaming|calibration|stoi\endcsname{300}
\expandafter\def\csname cv@g1.quality_median|audioseal_streaming|calibration|utmos\endcsname{3.91}
\expandafter\def\csname cvd@g1.quality_median|audioseal_streaming|calibration|utmos\endcsname{300}
\expandafter\def\csname cv@g1.quality_median|audioseal_streaming|calibration|visqol\endcsname{3.75}
\expandafter\def\csname cvd@g1.quality_median|audioseal_streaming|calibration|visqol\endcsname{300}
\expandafter\def\csname cv@g1.quality_median|aware_tol3|appraisal|pesq_wb\endcsname{3.73}
\expandafter\def\csname cvd@g1.quality_median|aware_tol3|appraisal|pesq_wb\endcsname{300}
\expandafter\def\csname cv@g1.quality_median|aware_tol3|appraisal|stoi\endcsname{0.970}
\expandafter\def\csname cvd@g1.quality_median|aware_tol3|appraisal|stoi\endcsname{300}
\expandafter\def\csname cv@g1.quality_median|aware_tol3|appraisal|utmos\endcsname{3.50}
\expandafter\def\csname cvd@g1.quality_median|aware_tol3|appraisal|utmos\endcsname{300}
\expandafter\def\csname cv@g1.quality_median|aware_tol3|appraisal|visqol\endcsname{4.09}
\expandafter\def\csname cvd@g1.quality_median|aware_tol3|appraisal|visqol\endcsname{300}
\expandafter\def\csname cv@g1.quality_median|aware_tol3|calibration|pesq_wb\endcsname{3.76}
\expandafter\def\csname cvd@g1.quality_median|aware_tol3|calibration|pesq_wb\endcsname{300}
\expandafter\def\csname cv@g1.quality_median|aware_tol3|calibration|stoi\endcsname{0.971}
\expandafter\def\csname cvd@g1.quality_median|aware_tol3|calibration|stoi\endcsname{300}
\expandafter\def\csname cv@g1.quality_median|aware_tol3|calibration|utmos\endcsname{3.59}
\expandafter\def\csname cvd@g1.quality_median|aware_tol3|calibration|utmos\endcsname{300}
\expandafter\def\csname cv@g1.quality_median|aware_tol3|calibration|visqol\endcsname{4.12}
\expandafter\def\csname cvd@g1.quality_median|aware_tol3|calibration|visqol\endcsname{300}
\expandafter\def\csname cv@g1.quality_median|aware_tol9|appraisal|pesq_wb\endcsname{4.47}
\expandafter\def\csname cvd@g1.quality_median|aware_tol9|appraisal|pesq_wb\endcsname{300}
\expandafter\def\csname cv@g1.quality_median|aware_tol9|appraisal|stoi\endcsname{0.992}
\expandafter\def\csname cvd@g1.quality_median|aware_tol9|appraisal|stoi\endcsname{300}
\expandafter\def\csname cv@g1.quality_median|aware_tol9|appraisal|utmos\endcsname{3.84}
\expandafter\def\csname cvd@g1.quality_median|aware_tol9|appraisal|utmos\endcsname{300}
\expandafter\def\csname cv@g1.quality_median|aware_tol9|appraisal|visqol\endcsname{4.43}
\expandafter\def\csname cvd@g1.quality_median|aware_tol9|appraisal|visqol\endcsname{300}
\expandafter\def\csname cv@g1.quality_median|aware_tol9|calibration|pesq_wb\endcsname{4.46}
\expandafter\def\csname cvd@g1.quality_median|aware_tol9|calibration|pesq_wb\endcsname{300}
\expandafter\def\csname cv@g1.quality_median|aware_tol9|calibration|stoi\endcsname{0.993}
\expandafter\def\csname cvd@g1.quality_median|aware_tol9|calibration|stoi\endcsname{300}
\expandafter\def\csname cv@g1.quality_median|aware_tol9|calibration|utmos\endcsname{3.90}
\expandafter\def\csname cvd@g1.quality_median|aware_tol9|calibration|utmos\endcsname{300}
\expandafter\def\csname cv@g1.quality_median|aware_tol9|calibration|visqol\endcsname{4.42}
\expandafter\def\csname cvd@g1.quality_median|aware_tol9|calibration|visqol\endcsname{300}
\expandafter\def\csname cv@g1.quality_median|aware|appraisal|pesq_wb\endcsname{4.28}
\expandafter\def\csname cvd@g1.quality_median|aware|appraisal|pesq_wb\endcsname{300}
\expandafter\def\csname cv@g1.quality_median|aware|appraisal|stoi\endcsname{0.985}
\expandafter\def\csname cvd@g1.quality_median|aware|appraisal|stoi\endcsname{300}
\expandafter\def\csname cv@g1.quality_median|aware|appraisal|utmos\endcsname{3.72}
\expandafter\def\csname cvd@g1.quality_median|aware|appraisal|utmos\endcsname{300}
\expandafter\def\csname cv@g1.quality_median|aware|appraisal|visqol\endcsname{4.31}
\expandafter\def\csname cvd@g1.quality_median|aware|appraisal|visqol\endcsname{300}
\expandafter\def\csname cv@g1.quality_median|aware|calibration|pesq_wb\endcsname{4.27}
\expandafter\def\csname cvd@g1.quality_median|aware|calibration|pesq_wb\endcsname{300}
\expandafter\def\csname cv@g1.quality_median|aware|calibration|stoi\endcsname{0.986}
\expandafter\def\csname cvd@g1.quality_median|aware|calibration|stoi\endcsname{300}
\expandafter\def\csname cv@g1.quality_median|aware|calibration|utmos\endcsname{3.80}
\expandafter\def\csname cvd@g1.quality_median|aware|calibration|utmos\endcsname{300}
\expandafter\def\csname cv@g1.quality_median|aware|calibration|visqol\endcsname{4.33}
\expandafter\def\csname cvd@g1.quality_median|aware|calibration|visqol\endcsname{300}
\expandafter\def\csname cv@g1.quality_median|craw_tp30|appraisal|pesq_wb\endcsname{4.15}
\expandafter\def\csname cvd@g1.quality_median|craw_tp30|appraisal|pesq_wb\endcsname{300}
\expandafter\def\csname cv@g1.quality_median|craw_tp30|appraisal|stoi\endcsname{0.974}
\expandafter\def\csname cvd@g1.quality_median|craw_tp30|appraisal|stoi\endcsname{300}
\expandafter\def\csname cv@g1.quality_median|craw_tp30|appraisal|utmos\endcsname{3.70}
\expandafter\def\csname cvd@g1.quality_median|craw_tp30|appraisal|utmos\endcsname{300}
\expandafter\def\csname cv@g1.quality_median|craw_tp30|appraisal|visqol\endcsname{3.62}
\expandafter\def\csname cvd@g1.quality_median|craw_tp30|appraisal|visqol\endcsname{300}
\expandafter\def\csname cv@g1.quality_median|craw_tp30|calibration|pesq_wb\endcsname{4.12}
\expandafter\def\csname cvd@g1.quality_median|craw_tp30|calibration|pesq_wb\endcsname{300}
\expandafter\def\csname cv@g1.quality_median|craw_tp30|calibration|stoi\endcsname{0.973}
\expandafter\def\csname cvd@g1.quality_median|craw_tp30|calibration|stoi\endcsname{300}
\expandafter\def\csname cv@g1.quality_median|craw_tp30|calibration|utmos\endcsname{3.70}
\expandafter\def\csname cvd@g1.quality_median|craw_tp30|calibration|utmos\endcsname{300}
\expandafter\def\csname cv@g1.quality_median|craw_tp30|calibration|visqol\endcsname{3.51}
\expandafter\def\csname cvd@g1.quality_median|craw_tp30|calibration|visqol\endcsname{300}
\expandafter\def\csname cv@g1.quality_median|craw_tp50|appraisal|pesq_wb\endcsname{4.31}
\expandafter\def\csname cvd@g1.quality_median|craw_tp50|appraisal|pesq_wb\endcsname{300}
\expandafter\def\csname cv@g1.quality_median|craw_tp50|appraisal|stoi\endcsname{0.987}
\expandafter\def\csname cvd@g1.quality_median|craw_tp50|appraisal|stoi\endcsname{300}
\expandafter\def\csname cv@g1.quality_median|craw_tp50|appraisal|utmos\endcsname{3.84}
\expandafter\def\csname cvd@g1.quality_median|craw_tp50|appraisal|utmos\endcsname{300}
\expandafter\def\csname cv@g1.quality_median|craw_tp50|appraisal|visqol\endcsname{4.12}
\expandafter\def\csname cvd@g1.quality_median|craw_tp50|appraisal|visqol\endcsname{300}
\expandafter\def\csname cv@g1.quality_median|craw_tp50|calibration|pesq_wb\endcsname{4.29}
\expandafter\def\csname cvd@g1.quality_median|craw_tp50|calibration|pesq_wb\endcsname{300}
\expandafter\def\csname cv@g1.quality_median|craw_tp50|calibration|stoi\endcsname{0.987}
\expandafter\def\csname cvd@g1.quality_median|craw_tp50|calibration|stoi\endcsname{300}
\expandafter\def\csname cv@g1.quality_median|craw_tp50|calibration|utmos\endcsname{3.84}
\expandafter\def\csname cvd@g1.quality_median|craw_tp50|calibration|utmos\endcsname{300}
\expandafter\def\csname cv@g1.quality_median|craw_tp50|calibration|visqol\endcsname{4.09}
\expandafter\def\csname cvd@g1.quality_median|craw_tp50|calibration|visqol\endcsname{300}
\expandafter\def\csname cv@g1.quality_median|craw|appraisal|pesq_wb\endcsname{3.69}
\expandafter\def\csname cvd@g1.quality_median|craw|appraisal|pesq_wb\endcsname{300}
\expandafter\def\csname cv@g1.quality_median|craw|appraisal|stoi\endcsname{0.961}
\expandafter\def\csname cvd@g1.quality_median|craw|appraisal|stoi\endcsname{300}
\expandafter\def\csname cv@g1.quality_median|craw|appraisal|utmos\endcsname{3.50}
\expandafter\def\csname cvd@g1.quality_median|craw|appraisal|utmos\endcsname{300}
\expandafter\def\csname cv@g1.quality_median|craw|appraisal|visqol\endcsname{2.59}
\expandafter\def\csname cvd@g1.quality_median|craw|appraisal|visqol\endcsname{300}
\expandafter\def\csname cv@g1.quality_median|craw|calibration|pesq_wb\endcsname{3.61}
\expandafter\def\csname cvd@g1.quality_median|craw|calibration|pesq_wb\endcsname{300}
\expandafter\def\csname cv@g1.quality_median|craw|calibration|stoi\endcsname{0.959}
\expandafter\def\csname cvd@g1.quality_median|craw|calibration|stoi\endcsname{300}
\expandafter\def\csname cv@g1.quality_median|craw|calibration|utmos\endcsname{3.51}
\expandafter\def\csname cvd@g1.quality_median|craw|calibration|utmos\endcsname{300}
\expandafter\def\csname cv@g1.quality_median|craw|calibration|visqol\endcsname{2.51}
\expandafter\def\csname cvd@g1.quality_median|craw|calibration|visqol\endcsname{300}
\expandafter\def\csname cv@g1.quality_median|perth|appraisal|pesq_wb\endcsname{4.41}
\expandafter\def\csname cvd@g1.quality_median|perth|appraisal|pesq_wb\endcsname{300}
\expandafter\def\csname cv@g1.quality_median|perth|appraisal|stoi\endcsname{0.994}
\expandafter\def\csname cvd@g1.quality_median|perth|appraisal|stoi\endcsname{300}
\expandafter\def\csname cv@g1.quality_median|perth|appraisal|utmos\endcsname{3.90}
\expandafter\def\csname cvd@g1.quality_median|perth|appraisal|utmos\endcsname{300}
\expandafter\def\csname cv@g1.quality_median|perth|appraisal|visqol\endcsname{4.42}
\expandafter\def\csname cvd@g1.quality_median|perth|appraisal|visqol\endcsname{300}
\expandafter\def\csname cv@g1.quality_median|perth|calibration|pesq_wb\endcsname{4.40}
\expandafter\def\csname cvd@g1.quality_median|perth|calibration|pesq_wb\endcsname{300}
\expandafter\def\csname cv@g1.quality_median|perth|calibration|stoi\endcsname{0.994}
\expandafter\def\csname cvd@g1.quality_median|perth|calibration|stoi\endcsname{300}
\expandafter\def\csname cv@g1.quality_median|perth|calibration|utmos\endcsname{3.94}
\expandafter\def\csname cvd@g1.quality_median|perth|calibration|utmos\endcsname{300}
\expandafter\def\csname cv@g1.quality_median|perth|calibration|visqol\endcsname{4.40}
\expandafter\def\csname cvd@g1.quality_median|perth|calibration|visqol\endcsname{300}
\expandafter\def\csname cv@g1.quality_median|timbre|appraisal|pesq_wb\endcsname{3.75}
\expandafter\def\csname cvd@g1.quality_median|timbre|appraisal|pesq_wb\endcsname{300}
\expandafter\def\csname cv@g1.quality_median|timbre|appraisal|stoi\endcsname{0.993}
\expandafter\def\csname cvd@g1.quality_median|timbre|appraisal|stoi\endcsname{300}
\expandafter\def\csname cv@g1.quality_median|timbre|appraisal|utmos\endcsname{3.72}
\expandafter\def\csname cvd@g1.quality_median|timbre|appraisal|utmos\endcsname{300}
\expandafter\def\csname cv@g1.quality_median|timbre|appraisal|visqol\endcsname{3.56}
\expandafter\def\csname cvd@g1.quality_median|timbre|appraisal|visqol\endcsname{300}
\expandafter\def\csname cv@g1.quality_median|timbre|calibration|pesq_wb\endcsname{3.67}
\expandafter\def\csname cvd@g1.quality_median|timbre|calibration|pesq_wb\endcsname{300}
\expandafter\def\csname cv@g1.quality_median|timbre|calibration|stoi\endcsname{0.993}
\expandafter\def\csname cvd@g1.quality_median|timbre|calibration|stoi\endcsname{300}
\expandafter\def\csname cv@g1.quality_median|timbre|calibration|utmos\endcsname{3.78}
\expandafter\def\csname cvd@g1.quality_median|timbre|calibration|utmos\endcsname{300}
\expandafter\def\csname cv@g1.quality_median|timbre|calibration|visqol\endcsname{3.57}
\expandafter\def\csname cvd@g1.quality_median|timbre|calibration|visqol\endcsname{300}
\expandafter\def\csname cv@g1.quality_median|wavmark|appraisal|pesq_wb\endcsname{4.21}
\expandafter\def\csname cvd@g1.quality_median|wavmark|appraisal|pesq_wb\endcsname{300}
\expandafter\def\csname cv@g1.quality_median|wavmark|appraisal|stoi\endcsname{0.998}
\expandafter\def\csname cvd@g1.quality_median|wavmark|appraisal|stoi\endcsname{300}
\expandafter\def\csname cv@g1.quality_median|wavmark|appraisal|utmos\endcsname{3.89}
\expandafter\def\csname cvd@g1.quality_median|wavmark|appraisal|utmos\endcsname{300}
\expandafter\def\csname cv@g1.quality_median|wavmark|appraisal|visqol\endcsname{3.79}
\expandafter\def\csname cvd@g1.quality_median|wavmark|appraisal|visqol\endcsname{300}
\expandafter\def\csname cv@g1.quality_median|wavmark|calibration|pesq_wb\endcsname{4.15}
\expandafter\def\csname cvd@g1.quality_median|wavmark|calibration|pesq_wb\endcsname{300}
\expandafter\def\csname cv@g1.quality_median|wavmark|calibration|stoi\endcsname{0.999}
\expandafter\def\csname cvd@g1.quality_median|wavmark|calibration|stoi\endcsname{300}
\expandafter\def\csname cv@g1.quality_median|wavmark|calibration|utmos\endcsname{3.91}
\expandafter\def\csname cvd@g1.quality_median|wavmark|calibration|utmos\endcsname{300}
\expandafter\def\csname cv@g1.quality_median|wavmark|calibration|visqol\endcsname{3.81}
\expandafter\def\csname cvd@g1.quality_median|wavmark|calibration|visqol\endcsname{300}
\expandafter\def\csname cv@g1.tau|audioseal_base|payload16|C0\endcsname{0.875}
\expandafter\def\csname cvd@g1.tau|audioseal_base|payload16|C0\endcsname{5{,}567}
\expandafter\def\csname cv@g1.tau|audioseal_base|payload16|P1\endcsname{0.875}
\expandafter\def\csname cvd@g1.tau|audioseal_base|payload16|P1\endcsname{5{,}567}
\expandafter\def\csname cv@g1.tau|audioseal_base|payload16|P1+A\endcsname{0.875}
\expandafter\def\csname cvd@g1.tau|audioseal_base|payload16|P1+A\endcsname{5{,}567}
\expandafter\def\csname cv@g1.tau|audioseal_base|payload16|P2\endcsname{0.875}
\expandafter\def\csname cvd@g1.tau|audioseal_base|payload16|P2\endcsname{5{,}567}
\expandafter\def\csname cv@g1.tau|audioseal_base|payload16|P2+A\endcsname{0.875}
\expandafter\def\csname cvd@g1.tau|audioseal_base|payload16|P2+A\endcsname{5{,}567}
\expandafter\def\csname cv@g1.tau|audioseal_base|payload16|P3\endcsname{0.812}
\expandafter\def\csname cvd@g1.tau|audioseal_base|payload16|P3\endcsname{5{,}567}
\expandafter\def\csname cv@g1.tau|audioseal_base|payload16|P3+A\endcsname{0.875}
\expandafter\def\csname cvd@g1.tau|audioseal_base|payload16|P3+A\endcsname{5{,}567}
\expandafter\def\csname cv@g1.tau|audioseal_base|payload16|P4a\endcsname{0.875}
\expandafter\def\csname cvd@g1.tau|audioseal_base|payload16|P4a\endcsname{5{,}567}
\expandafter\def\csname cv@g1.tau|audioseal_base|payload16|P4a+A\endcsname{0.875}
\expandafter\def\csname cvd@g1.tau|audioseal_base|payload16|P4a+A\endcsname{5{,}567}
\expandafter\def\csname cv@g1.tau|audioseal_base|presence|C0\endcsname{0.15}
\expandafter\def\csname cvd@g1.tau|audioseal_base|presence|C0\endcsname{5{,}567}
\expandafter\def\csname cv@g1.tau|audioseal_base|presence|P1\endcsname{0.156}
\expandafter\def\csname cvd@g1.tau|audioseal_base|presence|P1\endcsname{5{,}567}
\expandafter\def\csname cv@g1.tau|audioseal_base|presence|P1+A\endcsname{0.133}
\expandafter\def\csname cvd@g1.tau|audioseal_base|presence|P1+A\endcsname{5{,}567}
\expandafter\def\csname cv@g1.tau|audioseal_base|presence|P2\endcsname{0.142}
\expandafter\def\csname cvd@g1.tau|audioseal_base|presence|P2\endcsname{5{,}567}
\expandafter\def\csname cv@g1.tau|audioseal_base|presence|P2+A\endcsname{0.174}
\expandafter\def\csname cvd@g1.tau|audioseal_base|presence|P2+A\endcsname{5{,}567}
\expandafter\def\csname cv@g1.tau|audioseal_base|presence|P3\endcsname{0.153}
\expandafter\def\csname cvd@g1.tau|audioseal_base|presence|P3\endcsname{5{,}567}
\expandafter\def\csname cv@g1.tau|audioseal_base|presence|P3+A\endcsname{0.207}
\expandafter\def\csname cvd@g1.tau|audioseal_base|presence|P3+A\endcsname{5{,}567}
\expandafter\def\csname cv@g1.tau|audioseal_base|presence|P4a\endcsname{0.158}
\expandafter\def\csname cvd@g1.tau|audioseal_base|presence|P4a\endcsname{5{,}567}
\expandafter\def\csname cv@g1.tau|audioseal_base|presence|P4a+A\endcsname{0.177}
\expandafter\def\csname cvd@g1.tau|audioseal_base|presence|P4a+A\endcsname{5{,}567}
\expandafter\def\csname cv@g1.tau|audioseal_streaming|payload16|C0\endcsname{0.875}
\expandafter\def\csname cvd@g1.tau|audioseal_streaming|payload16|C0\endcsname{5{,}567}
\expandafter\def\csname cv@g1.tau|audioseal_streaming|payload16|P1\endcsname{0.875}
\expandafter\def\csname cvd@g1.tau|audioseal_streaming|payload16|P1\endcsname{5{,}567}
\expandafter\def\csname cv@g1.tau|audioseal_streaming|payload16|P1+A\endcsname{0.875}
\expandafter\def\csname cvd@g1.tau|audioseal_streaming|payload16|P1+A\endcsname{5{,}567}
\expandafter\def\csname cv@g1.tau|audioseal_streaming|payload16|P2\endcsname{0.875}
\expandafter\def\csname cvd@g1.tau|audioseal_streaming|payload16|P2\endcsname{5{,}567}
\expandafter\def\csname cv@g1.tau|audioseal_streaming|payload16|P2+A\endcsname{0.875}
\expandafter\def\csname cvd@g1.tau|audioseal_streaming|payload16|P2+A\endcsname{5{,}567}
\expandafter\def\csname cv@g1.tau|audioseal_streaming|payload16|P3\endcsname{0.875}
\expandafter\def\csname cvd@g1.tau|audioseal_streaming|payload16|P3\endcsname{5{,}567}
\expandafter\def\csname cv@g1.tau|audioseal_streaming|payload16|P3+A\endcsname{0.875}
\expandafter\def\csname cvd@g1.tau|audioseal_streaming|payload16|P3+A\endcsname{5{,}567}
\expandafter\def\csname cv@g1.tau|audioseal_streaming|payload16|P4a\endcsname{0.875}
\expandafter\def\csname cvd@g1.tau|audioseal_streaming|payload16|P4a\endcsname{5{,}567}
\expandafter\def\csname cv@g1.tau|audioseal_streaming|payload16|P4a+A\endcsname{0.875}
\expandafter\def\csname cvd@g1.tau|audioseal_streaming|payload16|P4a+A\endcsname{5{,}567}
\expandafter\def\csname cv@g1.tau|audioseal_streaming|presence|C0\endcsname{0.561}
\expandafter\def\csname cvd@g1.tau|audioseal_streaming|presence|C0\endcsname{5{,}567}
\expandafter\def\csname cv@g1.tau|audioseal_streaming|presence|P1\endcsname{0.00605}
\expandafter\def\csname cvd@g1.tau|audioseal_streaming|presence|P1\endcsname{5{,}567}
\expandafter\def\csname cv@g1.tau|audioseal_streaming|presence|P1+A\endcsname{0.00498}
\expandafter\def\csname cvd@g1.tau|audioseal_streaming|presence|P1+A\endcsname{5{,}567}
\expandafter\def\csname cv@g1.tau|audioseal_streaming|presence|P2\endcsname{0.263}
\expandafter\def\csname cvd@g1.tau|audioseal_streaming|presence|P2\endcsname{5{,}567}
\expandafter\def\csname cv@g1.tau|audioseal_streaming|presence|P2+A\endcsname{0.0199}
\expandafter\def\csname cvd@g1.tau|audioseal_streaming|presence|P2+A\endcsname{5{,}567}
\expandafter\def\csname cv@g1.tau|audioseal_streaming|presence|P3\endcsname{0.252}
\expandafter\def\csname cvd@g1.tau|audioseal_streaming|presence|P3\endcsname{5{,}567}
\expandafter\def\csname cv@g1.tau|audioseal_streaming|presence|P3+A\endcsname{0.353}
\expandafter\def\csname cvd@g1.tau|audioseal_streaming|presence|P3+A\endcsname{5{,}567}
\expandafter\def\csname cv@g1.tau|audioseal_streaming|presence|P4a\endcsname{0.196}
\expandafter\def\csname cvd@g1.tau|audioseal_streaming|presence|P4a\endcsname{5{,}567}
\expandafter\def\csname cv@g1.tau|audioseal_streaming|presence|P4a+A\endcsname{0.176}
\expandafter\def\csname cvd@g1.tau|audioseal_streaming|presence|P4a+A\endcsname{5{,}567}
\expandafter\def\csname cv@g1.tau|aware|payload20|C0\endcsname{0.85}
\expandafter\def\csname cvd@g1.tau|aware|payload20|C0\endcsname{5{,}567}
\expandafter\def\csname cv@g1.tau|aware|payload20|P1\endcsname{0.85}
\expandafter\def\csname cvd@g1.tau|aware|payload20|P1\endcsname{5{,}567}
\expandafter\def\csname cv@g1.tau|aware|payload20|P1+A\endcsname{0.85}
\expandafter\def\csname cvd@g1.tau|aware|payload20|P1+A\endcsname{5{,}567}
\expandafter\def\csname cv@g1.tau|aware|payload20|P2\endcsname{0.85}
\expandafter\def\csname cvd@g1.tau|aware|payload20|P2\endcsname{5{,}567}
\expandafter\def\csname cv@g1.tau|aware|payload20|P2+A\endcsname{0.85}
\expandafter\def\csname cvd@g1.tau|aware|payload20|P2+A\endcsname{5{,}567}
\expandafter\def\csname cv@g1.tau|aware|payload20|P3\endcsname{0.8}
\expandafter\def\csname cvd@g1.tau|aware|payload20|P3\endcsname{5{,}567}
\expandafter\def\csname cv@g1.tau|aware|payload20|P3+A\endcsname{0.85}
\expandafter\def\csname cvd@g1.tau|aware|payload20|P3+A\endcsname{5{,}567}
\expandafter\def\csname cv@g1.tau|aware|payload20|P4a\endcsname{0.8}
\expandafter\def\csname cvd@g1.tau|aware|payload20|P4a\endcsname{5{,}567}
\expandafter\def\csname cv@g1.tau|aware|payload20|P4a+A\endcsname{0.85}
\expandafter\def\csname cvd@g1.tau|aware|payload20|P4a+A\endcsname{5{,}567}
\expandafter\def\csname cv@g1.tau|aware|presence|C0\endcsname{0.547}
\expandafter\def\csname cvd@g1.tau|aware|presence|C0\endcsname{5{,}567}
\expandafter\def\csname cv@g1.tau|aware|presence|P1\endcsname{0.51}
\expandafter\def\csname cvd@g1.tau|aware|presence|P1\endcsname{5{,}567}
\expandafter\def\csname cv@g1.tau|aware|presence|P1+A\endcsname{0.558}
\expandafter\def\csname cvd@g1.tau|aware|presence|P1+A\endcsname{5{,}567}
\expandafter\def\csname cv@g1.tau|aware|presence|P2\endcsname{0.543}
\expandafter\def\csname cvd@g1.tau|aware|presence|P2\endcsname{5{,}567}
\expandafter\def\csname cv@g1.tau|aware|presence|P2+A\endcsname{0.562}
\expandafter\def\csname cvd@g1.tau|aware|presence|P2+A\endcsname{5{,}567}
\expandafter\def\csname cv@g1.tau|aware|presence|P3\endcsname{0.553}
\expandafter\def\csname cvd@g1.tau|aware|presence|P3\endcsname{5{,}567}
\expandafter\def\csname cv@g1.tau|aware|presence|P3+A\endcsname{0.554}
\expandafter\def\csname cvd@g1.tau|aware|presence|P3+A\endcsname{5{,}567}
\expandafter\def\csname cv@g1.tau|aware|presence|P4a\endcsname{0.568}
\expandafter\def\csname cvd@g1.tau|aware|presence|P4a\endcsname{5{,}567}
\expandafter\def\csname cv@g1.tau|aware|presence|P4a+A\endcsname{0.563}
\expandafter\def\csname cvd@g1.tau|aware|presence|P4a+A\endcsname{5{,}567}
\expandafter\def\csname cv@g1.tau|craw|payload10|C0\endcsname{1}
\expandafter\def\csname cvd@g1.tau|craw|payload10|C0\endcsname{5{,}567}
\expandafter\def\csname cv@g1.tau|craw|payload10|P1\endcsname{0.9}
\expandafter\def\csname cvd@g1.tau|craw|payload10|P1\endcsname{5{,}567}
\expandafter\def\csname cv@g1.tau|craw|payload10|P1+A\endcsname{1}
\expandafter\def\csname cvd@g1.tau|craw|payload10|P1+A\endcsname{5{,}567}
\expandafter\def\csname cv@g1.tau|craw|payload10|P2\endcsname{1}
\expandafter\def\csname cvd@g1.tau|craw|payload10|P2\endcsname{5{,}567}
\expandafter\def\csname cv@g1.tau|craw|payload10|P2+A\endcsname{0.9}
\expandafter\def\csname cvd@g1.tau|craw|payload10|P2+A\endcsname{5{,}567}
\expandafter\def\csname cv@g1.tau|craw|payload10|P3\endcsname{1}
\expandafter\def\csname cvd@g1.tau|craw|payload10|P3\endcsname{5{,}567}
\expandafter\def\csname cv@g1.tau|craw|payload10|P3+A\endcsname{1}
\expandafter\def\csname cvd@g1.tau|craw|payload10|P3+A\endcsname{5{,}567}
\expandafter\def\csname cv@g1.tau|craw|payload10|P4a\endcsname{0.9}
\expandafter\def\csname cvd@g1.tau|craw|payload10|P4a\endcsname{5{,}567}
\expandafter\def\csname cv@g1.tau|craw|payload10|P4a+A\endcsname{0.9}
\expandafter\def\csname cvd@g1.tau|craw|payload10|P4a+A\endcsname{5{,}567}
\expandafter\def\csname cv@g1.tau|perth|presence|C0\endcsname{0.905}
\expandafter\def\csname cvd@g1.tau|perth|presence|C0\endcsname{5{,}567}
\expandafter\def\csname cv@g1.tau|perth|presence|P1\endcsname{0.731}
\expandafter\def\csname cvd@g1.tau|perth|presence|P1\endcsname{5{,}567}
\expandafter\def\csname cv@g1.tau|perth|presence|P1+A\endcsname{0.563}
\expandafter\def\csname cvd@g1.tau|perth|presence|P1+A\endcsname{5{,}567}
\expandafter\def\csname cv@g1.tau|perth|presence|P2\endcsname{0.536}
\expandafter\def\csname cvd@g1.tau|perth|presence|P2\endcsname{5{,}567}
\expandafter\def\csname cv@g1.tau|perth|presence|P2+A\endcsname{0.524}
\expandafter\def\csname cvd@g1.tau|perth|presence|P2+A\endcsname{5{,}567}
\expandafter\def\csname cv@g1.tau|perth|presence|P3\endcsname{0.609}
\expandafter\def\csname cvd@g1.tau|perth|presence|P3\endcsname{5{,}567}
\expandafter\def\csname cv@g1.tau|perth|presence|P3+A\endcsname{0.514}
\expandafter\def\csname cvd@g1.tau|perth|presence|P3+A\endcsname{5{,}567}
\expandafter\def\csname cv@g1.tau|perth|presence|P4a\endcsname{0.459}
\expandafter\def\csname cvd@g1.tau|perth|presence|P4a\endcsname{5{,}567}
\expandafter\def\csname cv@g1.tau|perth|presence|P4a+A\endcsname{0.405}
\expandafter\def\csname cvd@g1.tau|perth|presence|P4a+A\endcsname{5{,}567}
\expandafter\def\csname cv@g1.tau|timbre|payload10|C0\endcsname{0.9}
\expandafter\def\csname cvd@g1.tau|timbre|payload10|C0\endcsname{5{,}567}
\expandafter\def\csname cv@g1.tau|timbre|payload10|P1\endcsname{0.9}
\expandafter\def\csname cvd@g1.tau|timbre|payload10|P1\endcsname{5{,}567}
\expandafter\def\csname cv@g1.tau|timbre|payload10|P1+A\endcsname{0.9}
\expandafter\def\csname cvd@g1.tau|timbre|payload10|P1+A\endcsname{5{,}567}
\expandafter\def\csname cv@g1.tau|timbre|payload10|P2\endcsname{1}
\expandafter\def\csname cvd@g1.tau|timbre|payload10|P2\endcsname{5{,}567}
\expandafter\def\csname cv@g1.tau|timbre|payload10|P2+A\endcsname{0.9}
\expandafter\def\csname cvd@g1.tau|timbre|payload10|P2+A\endcsname{5{,}567}
\expandafter\def\csname cv@g1.tau|timbre|payload10|P3\endcsname{0.9}
\expandafter\def\csname cvd@g1.tau|timbre|payload10|P3\endcsname{5{,}567}
\expandafter\def\csname cv@g1.tau|timbre|payload10|P3+A\endcsname{0.9}
\expandafter\def\csname cvd@g1.tau|timbre|payload10|P3+A\endcsname{5{,}567}
\expandafter\def\csname cv@g1.tau|timbre|payload10|P4a\endcsname{0.9}
\expandafter\def\csname cvd@g1.tau|timbre|payload10|P4a\endcsname{5{,}567}
\expandafter\def\csname cv@g1.tau|timbre|payload10|P4a+A\endcsname{0.9}
\expandafter\def\csname cvd@g1.tau|timbre|payload10|P4a+A\endcsname{5{,}567}
\expandafter\def\csname cv@g1.tau|wavmark|payload16|C0\endcsname{0}
\expandafter\def\csname cvd@g1.tau|wavmark|payload16|C0\endcsname{1{,}000}
\expandafter\def\csname cv@g1.tau|wavmark|payload16|P1\endcsname{0}
\expandafter\def\csname cvd@g1.tau|wavmark|payload16|P1\endcsname{1{,}000}
\expandafter\def\csname cv@g1.tau|wavmark|payload16|P1+A\endcsname{0}
\expandafter\def\csname cvd@g1.tau|wavmark|payload16|P1+A\endcsname{1{,}000}
\expandafter\def\csname cv@g1.tau|wavmark|payload16|P2\endcsname{0}
\expandafter\def\csname cvd@g1.tau|wavmark|payload16|P2\endcsname{1{,}000}
\expandafter\def\csname cv@g1.tau|wavmark|payload16|P2+A\endcsname{0}
\expandafter\def\csname cvd@g1.tau|wavmark|payload16|P2+A\endcsname{1{,}000}
\expandafter\def\csname cv@g1.tau|wavmark|payload16|P3\endcsname{0}
\expandafter\def\csname cvd@g1.tau|wavmark|payload16|P3\endcsname{1{,}000}
\expandafter\def\csname cv@g1.tau|wavmark|payload16|P3+A\endcsname{0}
\expandafter\def\csname cvd@g1.tau|wavmark|payload16|P3+A\endcsname{1{,}000}
\expandafter\def\csname cv@g1.tau|wavmark|payload16|P4a\endcsname{0}
\expandafter\def\csname cvd@g1.tau|wavmark|payload16|P4a\endcsname{1{,}000}
\expandafter\def\csname cv@g1.tau|wavmark|payload16|P4a+A\endcsname{0}
\expandafter\def\csname cvd@g1.tau|wavmark|payload16|P4a+A\endcsname{1{,}000}
\expandafter\def\csname cv@g2.FPR_ub95|audioseal_base|payload16|EVS_CA132\endcsname{0.000853}
\expandafter\def\csname cvn@g2.FPR_ub95|audioseal_base|payload16|EVS_CA132\endcsname{1}
\expandafter\def\csname cvd@g2.FPR_ub95|audioseal_base|payload16|EVS_CA132\endcsname{5{,}559}
\expandafter\def\csname cv@g2.FPR_ub95|audioseal_base|payload16|EVS_IO1265\endcsname{0.00139}
\expandafter\def\csname cvn@g2.FPR_ub95|audioseal_base|payload16|EVS_IO1265\endcsname{3}
\expandafter\def\csname cvd@g2.FPR_ub95|audioseal_base|payload16|EVS_IO1265\endcsname{5{,}559}
\expandafter\def\csname cv@g2.FPR_ub95|audioseal_base|payload16|EVS_SWB132\endcsname{0.00139}
\expandafter\def\csname cvn@g2.FPR_ub95|audioseal_base|payload16|EVS_SWB132\endcsname{3}
\expandafter\def\csname cvd@g2.FPR_ub95|audioseal_base|payload16|EVS_SWB132\endcsname{5{,}559}
\expandafter\def\csname cv@g2.FPR_ub95|audioseal_base|payload16|G729\endcsname{0.00189}
\expandafter\def\csname cvn@g2.FPR_ub95|audioseal_base|payload16|G729\endcsname{5}
\expandafter\def\csname cvd@g2.FPR_ub95|audioseal_base|payload16|G729\endcsname{5{,}559}
\expandafter\def\csname cv@g2.FPR_ub95|audioseal_base|payload16|G729_rand3\endcsname{0.00139}
\expandafter\def\csname cvn@g2.FPR_ub95|audioseal_base|payload16|G729_rand3\endcsname{3}
\expandafter\def\csname cvd@g2.FPR_ub95|audioseal_base|payload16|G729_rand3\endcsname{5{,}559}
\expandafter\def\csname cv@g2.FPR_ub95|audioseal_base|payload16|NB475\endcsname{0.00139}
\expandafter\def\csname cvn@g2.FPR_ub95|audioseal_base|payload16|NB475\endcsname{3}
\expandafter\def\csname cvd@g2.FPR_ub95|audioseal_base|payload16|NB475\endcsname{5{,}559}
\expandafter\def\csname cv@g2.FPR_ub95|audioseal_base|payload16|NB74\endcsname{0.00113}
\expandafter\def\csname cvn@g2.FPR_ub95|audioseal_base|payload16|NB74\endcsname{2}
\expandafter\def\csname cvd@g2.FPR_ub95|audioseal_base|payload16|NB74\endcsname{5{,}559}
\expandafter\def\csname cv@g2.FPR_ub95|audioseal_base|payload16|OP24_rand3_fec\endcsname{0.00113}
\expandafter\def\csname cvn@g2.FPR_ub95|audioseal_base|payload16|OP24_rand3_fec\endcsname{2}
\expandafter\def\csname cvd@g2.FPR_ub95|audioseal_base|payload16|OP24_rand3_fec\endcsname{5{,}559}
\expandafter\def\csname cv@g2.FPR_ub95|audioseal_base|payload16|P1_rand3\endcsname{0.000539}
\expandafter\def\csname cvn@g2.FPR_ub95|audioseal_base|payload16|P1_rand3\endcsname{0}
\expandafter\def\csname cvd@g2.FPR_ub95|audioseal_base|payload16|P1_rand3\endcsname{5{,}559}
\expandafter\def\csname cv@g2.FPR_ub95|audioseal_base|payload16|P2_jbm5\endcsname{0.000853}
\expandafter\def\csname cvn@g2.FPR_ub95|audioseal_base|payload16|P2_jbm5\endcsname{1}
\expandafter\def\csname cvd@g2.FPR_ub95|audioseal_base|payload16|P2_jbm5\endcsname{5{,}559}
\expandafter\def\csname cv@g2.FPR_ub95|audioseal_base|payload16|P3_rand3\endcsname{0.00113}
\expandafter\def\csname cvn@g2.FPR_ub95|audioseal_base|payload16|P3_rand3\endcsname{2}
\expandafter\def\csname cvd@g2.FPR_ub95|audioseal_base|payload16|P3_rand3\endcsname{5{,}559}
\expandafter\def\csname cv@g2.FPR_ub95|audioseal_base|payload16|WB660\endcsname{0.000539}
\expandafter\def\csname cvn@g2.FPR_ub95|audioseal_base|payload16|WB660\endcsname{0}
\expandafter\def\csname cvd@g2.FPR_ub95|audioseal_base|payload16|WB660\endcsname{5{,}559}
\expandafter\def\csname cv@g2.FPR_ub95|audioseal_base|presence|EVS_CA132\endcsname{0.00213}
\expandafter\def\csname cvn@g2.FPR_ub95|audioseal_base|presence|EVS_CA132\endcsname{6}
\expandafter\def\csname cvd@g2.FPR_ub95|audioseal_base|presence|EVS_CA132\endcsname{5{,}559}
\expandafter\def\csname cv@g2.FPR_ub95|audioseal_base|presence|EVS_IO1265\endcsname{0.000853}
\expandafter\def\csname cvn@g2.FPR_ub95|audioseal_base|presence|EVS_IO1265\endcsname{1}
\expandafter\def\csname cvd@g2.FPR_ub95|audioseal_base|presence|EVS_IO1265\endcsname{5{,}559}
\expandafter\def\csname cv@g2.FPR_ub95|audioseal_base|presence|EVS_SWB132\endcsname{0.000853}
\expandafter\def\csname cvn@g2.FPR_ub95|audioseal_base|presence|EVS_SWB132\endcsname{1}
\expandafter\def\csname cvd@g2.FPR_ub95|audioseal_base|presence|EVS_SWB132\endcsname{5{,}559}
\expandafter\def\csname cv@g2.FPR_ub95|audioseal_base|presence|G729\endcsname{0.00165}
\expandafter\def\csname cvn@g2.FPR_ub95|audioseal_base|presence|G729\endcsname{4}
\expandafter\def\csname cvd@g2.FPR_ub95|audioseal_base|presence|G729\endcsname{5{,}559}
\expandafter\def\csname cv@g2.FPR_ub95|audioseal_base|presence|G729_rand3\endcsname{0.00165}
\expandafter\def\csname cvn@g2.FPR_ub95|audioseal_base|presence|G729_rand3\endcsname{4}
\expandafter\def\csname cvd@g2.FPR_ub95|audioseal_base|presence|G729_rand3\endcsname{5{,}559}
\expandafter\def\csname cv@g2.FPR_ub95|audioseal_base|presence|NB475\endcsname{0.00139}
\expandafter\def\csname cvn@g2.FPR_ub95|audioseal_base|presence|NB475\endcsname{3}
\expandafter\def\csname cvd@g2.FPR_ub95|audioseal_base|presence|NB475\endcsname{5{,}559}
\expandafter\def\csname cv@g2.FPR_ub95|audioseal_base|presence|NB74\endcsname{0.000853}
\expandafter\def\csname cvn@g2.FPR_ub95|audioseal_base|presence|NB74\endcsname{1}
\expandafter\def\csname cvd@g2.FPR_ub95|audioseal_base|presence|NB74\endcsname{5{,}559}
\expandafter\def\csname cv@g2.FPR_ub95|audioseal_base|presence|OP24_rand3_fec\endcsname{0.00139}
\expandafter\def\csname cvn@g2.FPR_ub95|audioseal_base|presence|OP24_rand3_fec\endcsname{3}
\expandafter\def\csname cvd@g2.FPR_ub95|audioseal_base|presence|OP24_rand3_fec\endcsname{5{,}559}
\expandafter\def\csname cv@g2.FPR_ub95|audioseal_base|presence|P1_rand3\endcsname{0.000539}
\expandafter\def\csname cvn@g2.FPR_ub95|audioseal_base|presence|P1_rand3\endcsname{0}
\expandafter\def\csname cvd@g2.FPR_ub95|audioseal_base|presence|P1_rand3\endcsname{5{,}559}
\expandafter\def\csname cv@g2.FPR_ub95|audioseal_base|presence|P2_jbm5\endcsname{0.00165}
\expandafter\def\csname cvn@g2.FPR_ub95|audioseal_base|presence|P2_jbm5\endcsname{4}
\expandafter\def\csname cvd@g2.FPR_ub95|audioseal_base|presence|P2_jbm5\endcsname{5{,}559}
\expandafter\def\csname cv@g2.FPR_ub95|audioseal_base|presence|P3_rand3\endcsname{0.000853}
\expandafter\def\csname cvn@g2.FPR_ub95|audioseal_base|presence|P3_rand3\endcsname{1}
\expandafter\def\csname cvd@g2.FPR_ub95|audioseal_base|presence|P3_rand3\endcsname{5{,}559}
\expandafter\def\csname cv@g2.FPR_ub95|audioseal_base|presence|WB660\endcsname{0.00165}
\expandafter\def\csname cvn@g2.FPR_ub95|audioseal_base|presence|WB660\endcsname{4}
\expandafter\def\csname cvd@g2.FPR_ub95|audioseal_base|presence|WB660\endcsname{5{,}559}
\expandafter\def\csname cv@g2.FPR_ub95|audioseal_streaming|payload16|EVS_CA132\endcsname{0.000853}
\expandafter\def\csname cvn@g2.FPR_ub95|audioseal_streaming|payload16|EVS_CA132\endcsname{1}
\expandafter\def\csname cvd@g2.FPR_ub95|audioseal_streaming|payload16|EVS_CA132\endcsname{5{,}559}
\expandafter\def\csname cv@g2.FPR_ub95|audioseal_streaming|payload16|EVS_IO1265\endcsname{0.00113}
\expandafter\def\csname cvn@g2.FPR_ub95|audioseal_streaming|payload16|EVS_IO1265\endcsname{2}
\expandafter\def\csname cvd@g2.FPR_ub95|audioseal_streaming|payload16|EVS_IO1265\endcsname{5{,}559}
\expandafter\def\csname cv@g2.FPR_ub95|audioseal_streaming|payload16|EVS_SWB132\endcsname{0.000539}
\expandafter\def\csname cvn@g2.FPR_ub95|audioseal_streaming|payload16|EVS_SWB132\endcsname{0}
\expandafter\def\csname cvd@g2.FPR_ub95|audioseal_streaming|payload16|EVS_SWB132\endcsname{5{,}559}
\expandafter\def\csname cv@g2.FPR_ub95|audioseal_streaming|payload16|G729\endcsname{0.00139}
\expandafter\def\csname cvn@g2.FPR_ub95|audioseal_streaming|payload16|G729\endcsname{3}
\expandafter\def\csname cvd@g2.FPR_ub95|audioseal_streaming|payload16|G729\endcsname{5{,}559}
\expandafter\def\csname cv@g2.FPR_ub95|audioseal_streaming|payload16|G729_rand3\endcsname{0.00139}
\expandafter\def\csname cvn@g2.FPR_ub95|audioseal_streaming|payload16|G729_rand3\endcsname{3}
\expandafter\def\csname cvd@g2.FPR_ub95|audioseal_streaming|payload16|G729_rand3\endcsname{5{,}559}
\expandafter\def\csname cv@g2.FPR_ub95|audioseal_streaming|payload16|NB475\endcsname{0.00139}
\expandafter\def\csname cvn@g2.FPR_ub95|audioseal_streaming|payload16|NB475\endcsname{3}
\expandafter\def\csname cvd@g2.FPR_ub95|audioseal_streaming|payload16|NB475\endcsname{5{,}559}
\expandafter\def\csname cv@g2.FPR_ub95|audioseal_streaming|payload16|NB74\endcsname{0.00139}
\expandafter\def\csname cvn@g2.FPR_ub95|audioseal_streaming|payload16|NB74\endcsname{3}
\expandafter\def\csname cvd@g2.FPR_ub95|audioseal_streaming|payload16|NB74\endcsname{5{,}559}
\expandafter\def\csname cv@g2.FPR_ub95|audioseal_streaming|payload16|OP24_rand3_fec\endcsname{0.000539}
\expandafter\def\csname cvn@g2.FPR_ub95|audioseal_streaming|payload16|OP24_rand3_fec\endcsname{0}
\expandafter\def\csname cvd@g2.FPR_ub95|audioseal_streaming|payload16|OP24_rand3_fec\endcsname{5{,}559}
\expandafter\def\csname cv@g2.FPR_ub95|audioseal_streaming|payload16|P1_rand3\endcsname{0.000853}
\expandafter\def\csname cvn@g2.FPR_ub95|audioseal_streaming|payload16|P1_rand3\endcsname{1}
\expandafter\def\csname cvd@g2.FPR_ub95|audioseal_streaming|payload16|P1_rand3\endcsname{5{,}559}
\expandafter\def\csname cv@g2.FPR_ub95|audioseal_streaming|payload16|P2_jbm5\endcsname{0.000853}
\expandafter\def\csname cvn@g2.FPR_ub95|audioseal_streaming|payload16|P2_jbm5\endcsname{1}
\expandafter\def\csname cvd@g2.FPR_ub95|audioseal_streaming|payload16|P2_jbm5\endcsname{5{,}559}
\expandafter\def\csname cv@g2.FPR_ub95|audioseal_streaming|payload16|P3_rand3\endcsname{0.00139}
\expandafter\def\csname cvn@g2.FPR_ub95|audioseal_streaming|payload16|P3_rand3\endcsname{3}
\expandafter\def\csname cvd@g2.FPR_ub95|audioseal_streaming|payload16|P3_rand3\endcsname{5{,}559}
\expandafter\def\csname cv@g2.FPR_ub95|audioseal_streaming|payload16|WB660\endcsname{0.000853}
\expandafter\def\csname cvn@g2.FPR_ub95|audioseal_streaming|payload16|WB660\endcsname{1}
\expandafter\def\csname cvd@g2.FPR_ub95|audioseal_streaming|payload16|WB660\endcsname{5{,}559}
\expandafter\def\csname cv@g2.FPR_ub95|audioseal_streaming|presence|EVS_CA132\endcsname{0.00565}
\expandafter\def\csname cvn@g2.FPR_ub95|audioseal_streaming|presence|EVS_CA132\endcsname{22}
\expandafter\def\csname cvd@g2.FPR_ub95|audioseal_streaming|presence|EVS_CA132\endcsname{5{,}559}
\expandafter\def\csname cv@g2.FPR_ub95|audioseal_streaming|presence|EVS_IO1265\endcsname{0.00327}
\expandafter\def\csname cvn@g2.FPR_ub95|audioseal_streaming|presence|EVS_IO1265\endcsname{11}
\expandafter\def\csname cvd@g2.FPR_ub95|audioseal_streaming|presence|EVS_IO1265\endcsname{5{,}559}
\expandafter\def\csname cv@g2.FPR_ub95|audioseal_streaming|presence|EVS_SWB132\endcsname{0.00139}
\expandafter\def\csname cvn@g2.FPR_ub95|audioseal_streaming|presence|EVS_SWB132\endcsname{3}
\expandafter\def\csname cvd@g2.FPR_ub95|audioseal_streaming|presence|EVS_SWB132\endcsname{5{,}559}
\expandafter\def\csname cv@g2.FPR_ub95|audioseal_streaming|presence|G729\endcsname{0.000853}
\expandafter\def\csname cvn@g2.FPR_ub95|audioseal_streaming|presence|G729\endcsname{1}
\expandafter\def\csname cvd@g2.FPR_ub95|audioseal_streaming|presence|G729\endcsname{5{,}559}
\expandafter\def\csname cv@g2.FPR_ub95|audioseal_streaming|presence|G729_rand3\endcsname{0.000853}
\expandafter\def\csname cvn@g2.FPR_ub95|audioseal_streaming|presence|G729_rand3\endcsname{1}
\expandafter\def\csname cvd@g2.FPR_ub95|audioseal_streaming|presence|G729_rand3\endcsname{5{,}559}
\expandafter\def\csname cv@g2.FPR_ub95|audioseal_streaming|presence|NB475\endcsname{0.000853}
\expandafter\def\csname cvn@g2.FPR_ub95|audioseal_streaming|presence|NB475\endcsname{1}
\expandafter\def\csname cvd@g2.FPR_ub95|audioseal_streaming|presence|NB475\endcsname{5{,}559}
\expandafter\def\csname cv@g2.FPR_ub95|audioseal_streaming|presence|NB74\endcsname{0.000853}
\expandafter\def\csname cvn@g2.FPR_ub95|audioseal_streaming|presence|NB74\endcsname{1}
\expandafter\def\csname cvd@g2.FPR_ub95|audioseal_streaming|presence|NB74\endcsname{5{,}559}
\expandafter\def\csname cv@g2.FPR_ub95|audioseal_streaming|presence|OP24_rand3_fec\endcsname{0.000539}
\expandafter\def\csname cvn@g2.FPR_ub95|audioseal_streaming|presence|OP24_rand3_fec\endcsname{0}
\expandafter\def\csname cvd@g2.FPR_ub95|audioseal_streaming|presence|OP24_rand3_fec\endcsname{5{,}559}
\expandafter\def\csname cv@g2.FPR_ub95|audioseal_streaming|presence|P1_rand3\endcsname{0.00236}
\expandafter\def\csname cvn@g2.FPR_ub95|audioseal_streaming|presence|P1_rand3\endcsname{7}
\expandafter\def\csname cvd@g2.FPR_ub95|audioseal_streaming|presence|P1_rand3\endcsname{5{,}559}
\expandafter\def\csname cv@g2.FPR_ub95|audioseal_streaming|presence|P2_jbm5\endcsname{0.00648}
\expandafter\def\csname cvn@g2.FPR_ub95|audioseal_streaming|presence|P2_jbm5\endcsname{26}
\expandafter\def\csname cvd@g2.FPR_ub95|audioseal_streaming|presence|P2_jbm5\endcsname{5{,}559}
\expandafter\def\csname cv@g2.FPR_ub95|audioseal_streaming|presence|P3_rand3\endcsname{0.000853}
\expandafter\def\csname cvn@g2.FPR_ub95|audioseal_streaming|presence|P3_rand3\endcsname{1}
\expandafter\def\csname cvd@g2.FPR_ub95|audioseal_streaming|presence|P3_rand3\endcsname{5{,}559}
\expandafter\def\csname cv@g2.FPR_ub95|audioseal_streaming|presence|WB660\endcsname{0.00236}
\expandafter\def\csname cvn@g2.FPR_ub95|audioseal_streaming|presence|WB660\endcsname{7}
\expandafter\def\csname cvd@g2.FPR_ub95|audioseal_streaming|presence|WB660\endcsname{5{,}559}
\expandafter\def\csname cv@g2.FPR_ub95|aware|payload20|EVS_CA132\endcsname{0.000853}
\expandafter\def\csname cvn@g2.FPR_ub95|aware|payload20|EVS_CA132\endcsname{1}
\expandafter\def\csname cvd@g2.FPR_ub95|aware|payload20|EVS_CA132\endcsname{5{,}559}
\expandafter\def\csname cv@g2.FPR_ub95|aware|payload20|EVS_IO1265\endcsname{0.000853}
\expandafter\def\csname cvn@g2.FPR_ub95|aware|payload20|EVS_IO1265\endcsname{1}
\expandafter\def\csname cvd@g2.FPR_ub95|aware|payload20|EVS_IO1265\endcsname{5{,}559}
\expandafter\def\csname cv@g2.FPR_ub95|aware|payload20|EVS_SWB132\endcsname{0.000853}
\expandafter\def\csname cvn@g2.FPR_ub95|aware|payload20|EVS_SWB132\endcsname{1}
\expandafter\def\csname cvd@g2.FPR_ub95|aware|payload20|EVS_SWB132\endcsname{5{,}559}
\expandafter\def\csname cv@g2.FPR_ub95|aware|payload20|G729\endcsname{0.000853}
\expandafter\def\csname cvn@g2.FPR_ub95|aware|payload20|G729\endcsname{1}
\expandafter\def\csname cvd@g2.FPR_ub95|aware|payload20|G729\endcsname{5{,}559}
\expandafter\def\csname cv@g2.FPR_ub95|aware|payload20|G729_rand3\endcsname{0.000853}
\expandafter\def\csname cvn@g2.FPR_ub95|aware|payload20|G729_rand3\endcsname{1}
\expandafter\def\csname cvd@g2.FPR_ub95|aware|payload20|G729_rand3\endcsname{5{,}559}
\expandafter\def\csname cv@g2.FPR_ub95|aware|payload20|NB475\endcsname{0.00139}
\expandafter\def\csname cvn@g2.FPR_ub95|aware|payload20|NB475\endcsname{3}
\expandafter\def\csname cvd@g2.FPR_ub95|aware|payload20|NB475\endcsname{5{,}559}
\expandafter\def\csname cv@g2.FPR_ub95|aware|payload20|NB74\endcsname{0.000853}
\expandafter\def\csname cvn@g2.FPR_ub95|aware|payload20|NB74\endcsname{1}
\expandafter\def\csname cvd@g2.FPR_ub95|aware|payload20|NB74\endcsname{5{,}559}
\expandafter\def\csname cv@g2.FPR_ub95|aware|payload20|OP24_rand3_fec\endcsname{0.0026}
\expandafter\def\csname cvn@g2.FPR_ub95|aware|payload20|OP24_rand3_fec\endcsname{8}
\expandafter\def\csname cvd@g2.FPR_ub95|aware|payload20|OP24_rand3_fec\endcsname{5{,}559}
\expandafter\def\csname cv@g2.FPR_ub95|aware|payload20|P1_rand3\endcsname{0.000853}
\expandafter\def\csname cvn@g2.FPR_ub95|aware|payload20|P1_rand3\endcsname{1}
\expandafter\def\csname cvd@g2.FPR_ub95|aware|payload20|P1_rand3\endcsname{5{,}559}
\expandafter\def\csname cv@g2.FPR_ub95|aware|payload20|P2_jbm5\endcsname{0.00189}
\expandafter\def\csname cvn@g2.FPR_ub95|aware|payload20|P2_jbm5\endcsname{5}
\expandafter\def\csname cvd@g2.FPR_ub95|aware|payload20|P2_jbm5\endcsname{5{,}559}
\expandafter\def\csname cv@g2.FPR_ub95|aware|payload20|P3_rand3\endcsname{0.00139}
\expandafter\def\csname cvn@g2.FPR_ub95|aware|payload20|P3_rand3\endcsname{3}
\expandafter\def\csname cvd@g2.FPR_ub95|aware|payload20|P3_rand3\endcsname{5{,}559}
\expandafter\def\csname cv@g2.FPR_ub95|aware|payload20|WB660\endcsname{0.00113}
\expandafter\def\csname cvn@g2.FPR_ub95|aware|payload20|WB660\endcsname{2}
\expandafter\def\csname cvd@g2.FPR_ub95|aware|payload20|WB660\endcsname{5{,}559}
\expandafter\def\csname cv@g2.FPR_ub95|aware|presence|EVS_CA132\endcsname{0.00349}
\expandafter\def\csname cvn@g2.FPR_ub95|aware|presence|EVS_CA132\endcsname{12}
\expandafter\def\csname cvd@g2.FPR_ub95|aware|presence|EVS_CA132\endcsname{5{,}559}
\expandafter\def\csname cv@g2.FPR_ub95|aware|presence|EVS_IO1265\endcsname{0.00165}
\expandafter\def\csname cvn@g2.FPR_ub95|aware|presence|EVS_IO1265\endcsname{4}
\expandafter\def\csname cvd@g2.FPR_ub95|aware|presence|EVS_IO1265\endcsname{5{,}559}
\expandafter\def\csname cv@g2.FPR_ub95|aware|presence|EVS_SWB132\endcsname{0.00282}
\expandafter\def\csname cvn@g2.FPR_ub95|aware|presence|EVS_SWB132\endcsname{9}
\expandafter\def\csname cvd@g2.FPR_ub95|aware|presence|EVS_SWB132\endcsname{5{,}559}
\expandafter\def\csname cv@g2.FPR_ub95|aware|presence|G729\endcsname{0.00189}
\expandafter\def\csname cvn@g2.FPR_ub95|aware|presence|G729\endcsname{5}
\expandafter\def\csname cvd@g2.FPR_ub95|aware|presence|G729\endcsname{5{,}559}
\expandafter\def\csname cv@g2.FPR_ub95|aware|presence|G729_rand3\endcsname{0.00349}
\expandafter\def\csname cvn@g2.FPR_ub95|aware|presence|G729_rand3\endcsname{12}
\expandafter\def\csname cvd@g2.FPR_ub95|aware|presence|G729_rand3\endcsname{5{,}559}
\expandafter\def\csname cv@g2.FPR_ub95|aware|presence|NB475\endcsname{0.00113}
\expandafter\def\csname cvn@g2.FPR_ub95|aware|presence|NB475\endcsname{2}
\expandafter\def\csname cvd@g2.FPR_ub95|aware|presence|NB475\endcsname{5{,}559}
\expandafter\def\csname cv@g2.FPR_ub95|aware|presence|NB74\endcsname{0.00236}
\expandafter\def\csname cvn@g2.FPR_ub95|aware|presence|NB74\endcsname{7}
\expandafter\def\csname cvd@g2.FPR_ub95|aware|presence|NB74\endcsname{5{,}559}
\expandafter\def\csname cv@g2.FPR_ub95|aware|presence|OP24_rand3_fec\endcsname{0.00305}
\expandafter\def\csname cvn@g2.FPR_ub95|aware|presence|OP24_rand3_fec\endcsname{10}
\expandafter\def\csname cvd@g2.FPR_ub95|aware|presence|OP24_rand3_fec\endcsname{5{,}559}
\expandafter\def\csname cv@g2.FPR_ub95|aware|presence|P1_rand3\endcsname{0.0026}
\expandafter\def\csname cvn@g2.FPR_ub95|aware|presence|P1_rand3\endcsname{8}
\expandafter\def\csname cvd@g2.FPR_ub95|aware|presence|P1_rand3\endcsname{5{,}559}
\expandafter\def\csname cv@g2.FPR_ub95|aware|presence|P2_jbm5\endcsname{0.0026}
\expandafter\def\csname cvn@g2.FPR_ub95|aware|presence|P2_jbm5\endcsname{8}
\expandafter\def\csname cvd@g2.FPR_ub95|aware|presence|P2_jbm5\endcsname{5{,}559}
\expandafter\def\csname cv@g2.FPR_ub95|aware|presence|P3_rand3\endcsname{0.000853}
\expandafter\def\csname cvn@g2.FPR_ub95|aware|presence|P3_rand3\endcsname{1}
\expandafter\def\csname cvd@g2.FPR_ub95|aware|presence|P3_rand3\endcsname{5{,}559}
\expandafter\def\csname cv@g2.FPR_ub95|aware|presence|WB660\endcsname{0.0026}
\expandafter\def\csname cvn@g2.FPR_ub95|aware|presence|WB660\endcsname{8}
\expandafter\def\csname cvd@g2.FPR_ub95|aware|presence|WB660\endcsname{5{,}559}
\expandafter\def\csname cv@g2.FPR_ub95|craw|payload10|EVS_CA132\endcsname{0.00165}
\expandafter\def\csname cvn@g2.FPR_ub95|craw|payload10|EVS_CA132\endcsname{4}
\expandafter\def\csname cvd@g2.FPR_ub95|craw|payload10|EVS_CA132\endcsname{5{,}559}
\expandafter\def\csname cv@g2.FPR_ub95|craw|payload10|EVS_IO1265\endcsname{0.000539}
\expandafter\def\csname cvn@g2.FPR_ub95|craw|payload10|EVS_IO1265\endcsname{0}
\expandafter\def\csname cvd@g2.FPR_ub95|craw|payload10|EVS_IO1265\endcsname{5{,}559}
\expandafter\def\csname cv@g2.FPR_ub95|craw|payload10|EVS_SWB132\endcsname{0.000539}
\expandafter\def\csname cvn@g2.FPR_ub95|craw|payload10|EVS_SWB132\endcsname{0}
\expandafter\def\csname cvd@g2.FPR_ub95|craw|payload10|EVS_SWB132\endcsname{5{,}559}
\expandafter\def\csname cv@g2.FPR_ub95|craw|payload10|G729\endcsname{0.000539}
\expandafter\def\csname cvn@g2.FPR_ub95|craw|payload10|G729\endcsname{0}
\expandafter\def\csname cvd@g2.FPR_ub95|craw|payload10|G729\endcsname{5{,}559}
\expandafter\def\csname cv@g2.FPR_ub95|craw|payload10|G729_rand3\endcsname{0.00236}
\expandafter\def\csname cvn@g2.FPR_ub95|craw|payload10|G729_rand3\endcsname{7}
\expandafter\def\csname cvd@g2.FPR_ub95|craw|payload10|G729_rand3\endcsname{5{,}559}
\expandafter\def\csname cv@g2.FPR_ub95|craw|payload10|NB475\endcsname{0.00189}
\expandafter\def\csname cvn@g2.FPR_ub95|craw|payload10|NB475\endcsname{5}
\expandafter\def\csname cvd@g2.FPR_ub95|craw|payload10|NB475\endcsname{5{,}559}
\expandafter\def\csname cv@g2.FPR_ub95|craw|payload10|NB74\endcsname{0.00213}
\expandafter\def\csname cvn@g2.FPR_ub95|craw|payload10|NB74\endcsname{6}
\expandafter\def\csname cvd@g2.FPR_ub95|craw|payload10|NB74\endcsname{5{,}559}
\expandafter\def\csname cv@g2.FPR_ub95|craw|payload10|OP24_rand3_fec\endcsname{0.000539}
\expandafter\def\csname cvn@g2.FPR_ub95|craw|payload10|OP24_rand3_fec\endcsname{0}
\expandafter\def\csname cvd@g2.FPR_ub95|craw|payload10|OP24_rand3_fec\endcsname{5{,}559}
\expandafter\def\csname cv@g2.FPR_ub95|craw|payload10|P1_rand3\endcsname{0.000539}
\expandafter\def\csname cvn@g2.FPR_ub95|craw|payload10|P1_rand3\endcsname{0}
\expandafter\def\csname cvd@g2.FPR_ub95|craw|payload10|P1_rand3\endcsname{5{,}559}
\expandafter\def\csname cv@g2.FPR_ub95|craw|payload10|P2_jbm5\endcsname{0.000539}
\expandafter\def\csname cvn@g2.FPR_ub95|craw|payload10|P2_jbm5\endcsname{0}
\expandafter\def\csname cvd@g2.FPR_ub95|craw|payload10|P2_jbm5\endcsname{5{,}559}
\expandafter\def\csname cv@g2.FPR_ub95|craw|payload10|P3_rand3\endcsname{0.00165}
\expandafter\def\csname cvn@g2.FPR_ub95|craw|payload10|P3_rand3\endcsname{4}
\expandafter\def\csname cvd@g2.FPR_ub95|craw|payload10|P3_rand3\endcsname{5{,}559}
\expandafter\def\csname cv@g2.FPR_ub95|craw|payload10|WB660\endcsname{0.00165}
\expandafter\def\csname cvn@g2.FPR_ub95|craw|payload10|WB660\endcsname{4}
\expandafter\def\csname cvd@g2.FPR_ub95|craw|payload10|WB660\endcsname{5{,}559}
\expandafter\def\csname cv@g2.FPR_ub95|perth|presence|EVS_CA132\endcsname{0.00236}
\expandafter\def\csname cvn@g2.FPR_ub95|perth|presence|EVS_CA132\endcsname{7}
\expandafter\def\csname cvd@g2.FPR_ub95|perth|presence|EVS_CA132\endcsname{5{,}559}
\expandafter\def\csname cv@g2.FPR_ub95|perth|presence|EVS_IO1265\endcsname{0.00282}
\expandafter\def\csname cvn@g2.FPR_ub95|perth|presence|EVS_IO1265\endcsname{9}
\expandafter\def\csname cvd@g2.FPR_ub95|perth|presence|EVS_IO1265\endcsname{5{,}559}
\expandafter\def\csname cv@g2.FPR_ub95|perth|presence|EVS_SWB132\endcsname{0.00282}
\expandafter\def\csname cvn@g2.FPR_ub95|perth|presence|EVS_SWB132\endcsname{9}
\expandafter\def\csname cvd@g2.FPR_ub95|perth|presence|EVS_SWB132\endcsname{5{,}559}
\expandafter\def\csname cv@g2.FPR_ub95|perth|presence|G729\endcsname{0.00113}
\expandafter\def\csname cvn@g2.FPR_ub95|perth|presence|G729\endcsname{2}
\expandafter\def\csname cvd@g2.FPR_ub95|perth|presence|G729\endcsname{5{,}559}
\expandafter\def\csname cv@g2.FPR_ub95|perth|presence|G729_rand3\endcsname{0.00113}
\expandafter\def\csname cvn@g2.FPR_ub95|perth|presence|G729_rand3\endcsname{2}
\expandafter\def\csname cvd@g2.FPR_ub95|perth|presence|G729_rand3\endcsname{5{,}559}
\expandafter\def\csname cv@g2.FPR_ub95|perth|presence|NB475\endcsname{0.00305}
\expandafter\def\csname cvn@g2.FPR_ub95|perth|presence|NB475\endcsname{10}
\expandafter\def\csname cvd@g2.FPR_ub95|perth|presence|NB475\endcsname{5{,}559}
\expandafter\def\csname cv@g2.FPR_ub95|perth|presence|NB74\endcsname{0.00189}
\expandafter\def\csname cvn@g2.FPR_ub95|perth|presence|NB74\endcsname{5}
\expandafter\def\csname cvd@g2.FPR_ub95|perth|presence|NB74\endcsname{5{,}559}
\expandafter\def\csname cv@g2.FPR_ub95|perth|presence|OP24_rand3_fec\endcsname{0.00305}
\expandafter\def\csname cvn@g2.FPR_ub95|perth|presence|OP24_rand3_fec\endcsname{10}
\expandafter\def\csname cvd@g2.FPR_ub95|perth|presence|OP24_rand3_fec\endcsname{5{,}559}
\expandafter\def\csname cv@g2.FPR_ub95|perth|presence|P1_rand3\endcsname{0.000853}
\expandafter\def\csname cvn@g2.FPR_ub95|perth|presence|P1_rand3\endcsname{1}
\expandafter\def\csname cvd@g2.FPR_ub95|perth|presence|P1_rand3\endcsname{5{,}559}
\expandafter\def\csname cv@g2.FPR_ub95|perth|presence|P2_jbm5\endcsname{0.00213}
\expandafter\def\csname cvn@g2.FPR_ub95|perth|presence|P2_jbm5\endcsname{6}
\expandafter\def\csname cvd@g2.FPR_ub95|perth|presence|P2_jbm5\endcsname{5{,}559}
\expandafter\def\csname cv@g2.FPR_ub95|perth|presence|P3_rand3\endcsname{0.00165}
\expandafter\def\csname cvn@g2.FPR_ub95|perth|presence|P3_rand3\endcsname{4}
\expandafter\def\csname cvd@g2.FPR_ub95|perth|presence|P3_rand3\endcsname{5{,}559}
\expandafter\def\csname cv@g2.FPR_ub95|perth|presence|WB660\endcsname{0.00113}
\expandafter\def\csname cvn@g2.FPR_ub95|perth|presence|WB660\endcsname{2}
\expandafter\def\csname cvd@g2.FPR_ub95|perth|presence|WB660\endcsname{5{,}559}
\expandafter\def\csname cv@g2.FT|audioseal_base|2s|C0|TPR_default\endcsname{1}
\expandafter\def\csname cvlo@g2.FT|audioseal_base|2s|C0|TPR_default\endcsname{100.0}
\expandafter\def\csname cvhi@g2.FT|audioseal_base|2s|C0|TPR_default\endcsname{100.0}
\expandafter\def\csname cvn@g2.FT|audioseal_base|2s|C0|TPR_default\endcsname{300}
\expandafter\def\csname cvd@g2.FT|audioseal_base|2s|C0|TPR_default\endcsname{300}
\expandafter\def\csname cv@g2.FT|audioseal_base|2s|C0|payload16|FPR_ub95\endcsname{0.000853}
\expandafter\def\csname cvn@g2.FT|audioseal_base|2s|C0|payload16|FPR_ub95\endcsname{1}
\expandafter\def\csname cvd@g2.FT|audioseal_base|2s|C0|payload16|FPR_ub95\endcsname{5{,}559}
\expandafter\def\csname cv@g2.FT|audioseal_base|2s|C0|payload16|TPR_calibrated\endcsname{1}
\expandafter\def\csname cvlo@g2.FT|audioseal_base|2s|C0|payload16|TPR_calibrated\endcsname{100.0}
\expandafter\def\csname cvhi@g2.FT|audioseal_base|2s|C0|payload16|TPR_calibrated\endcsname{100.0}
\expandafter\def\csname cvn@g2.FT|audioseal_base|2s|C0|payload16|TPR_calibrated\endcsname{300}
\expandafter\def\csname cvd@g2.FT|audioseal_base|2s|C0|payload16|TPR_calibrated\endcsname{300}
\expandafter\def\csname cv@g2.FT|audioseal_base|2s|C0|presence|FPR_ub95\endcsname{0.00189}
\expandafter\def\csname cvn@g2.FT|audioseal_base|2s|C0|presence|FPR_ub95\endcsname{5}
\expandafter\def\csname cvd@g2.FT|audioseal_base|2s|C0|presence|FPR_ub95\endcsname{5{,}559}
\expandafter\def\csname cv@g2.FT|audioseal_base|2s|C0|presence|TPR_calibrated\endcsname{1}
\expandafter\def\csname cvlo@g2.FT|audioseal_base|2s|C0|presence|TPR_calibrated\endcsname{100.0}
\expandafter\def\csname cvhi@g2.FT|audioseal_base|2s|C0|presence|TPR_calibrated\endcsname{100.0}
\expandafter\def\csname cvn@g2.FT|audioseal_base|2s|C0|presence|TPR_calibrated\endcsname{300}
\expandafter\def\csname cvd@g2.FT|audioseal_base|2s|C0|presence|TPR_calibrated\endcsname{300}
\expandafter\def\csname cv@g2.FT|audioseal_base|2s|P1|TPR_default\endcsname{0.0533}
\expandafter\def\csname cvlo@g2.FT|audioseal_base|2s|P1|TPR_default\endcsname{2.7}
\expandafter\def\csname cvhi@g2.FT|audioseal_base|2s|P1|TPR_default\endcsname{8.6}
\expandafter\def\csname cvn@g2.FT|audioseal_base|2s|P1|TPR_default\endcsname{16}
\expandafter\def\csname cvd@g2.FT|audioseal_base|2s|P1|TPR_default\endcsname{300}
\expandafter\def\csname cv@g2.FT|audioseal_base|2s|P1|payload16|FPR_ub95\endcsname{0.00113}
\expandafter\def\csname cvn@g2.FT|audioseal_base|2s|P1|payload16|FPR_ub95\endcsname{2}
\expandafter\def\csname cvd@g2.FT|audioseal_base|2s|P1|payload16|FPR_ub95\endcsname{5{,}559}
\expandafter\def\csname cv@g2.FT|audioseal_base|2s|P1|payload16|TPR_calibrated\endcsname{0}
\expandafter\def\csname cvlo@g2.FT|audioseal_base|2s|P1|payload16|TPR_calibrated\endcsname{0.0}
\expandafter\def\csname cvhi@g2.FT|audioseal_base|2s|P1|payload16|TPR_calibrated\endcsname{0.0}
\expandafter\def\csname cvn@g2.FT|audioseal_base|2s|P1|payload16|TPR_calibrated\endcsname{0}
\expandafter\def\csname cvd@g2.FT|audioseal_base|2s|P1|payload16|TPR_calibrated\endcsname{300}
\expandafter\def\csname cv@g2.FT|audioseal_base|2s|P1|presence|FPR_ub95\endcsname{0.000853}
\expandafter\def\csname cvn@g2.FT|audioseal_base|2s|P1|presence|FPR_ub95\endcsname{1}
\expandafter\def\csname cvd@g2.FT|audioseal_base|2s|P1|presence|FPR_ub95\endcsname{5{,}559}
\expandafter\def\csname cv@g2.FT|audioseal_base|2s|P1|presence|TPR_calibrated\endcsname{0.453}
\expandafter\def\csname cvlo@g2.FT|audioseal_base|2s|P1|presence|TPR_calibrated\endcsname{37.7}
\expandafter\def\csname cvhi@g2.FT|audioseal_base|2s|P1|presence|TPR_calibrated\endcsname{53.2}
\expandafter\def\csname cvn@g2.FT|audioseal_base|2s|P1|presence|TPR_calibrated\endcsname{136}
\expandafter\def\csname cvd@g2.FT|audioseal_base|2s|P1|presence|TPR_calibrated\endcsname{300}
\expandafter\def\csname cv@g2.FT|audioseal_base|2s|P2|TPR_default\endcsname{0.237}
\expandafter\def\csname cvlo@g2.FT|audioseal_base|2s|P2|TPR_default\endcsname{18.7}
\expandafter\def\csname cvhi@g2.FT|audioseal_base|2s|P2|TPR_default\endcsname{28.9}
\expandafter\def\csname cvn@g2.FT|audioseal_base|2s|P2|TPR_default\endcsname{71}
\expandafter\def\csname cvd@g2.FT|audioseal_base|2s|P2|TPR_default\endcsname{300}
\expandafter\def\csname cv@g2.FT|audioseal_base|2s|P2|payload16|FPR_ub95\endcsname{0.00139}
\expandafter\def\csname cvn@g2.FT|audioseal_base|2s|P2|payload16|FPR_ub95\endcsname{3}
\expandafter\def\csname cvd@g2.FT|audioseal_base|2s|P2|payload16|FPR_ub95\endcsname{5{,}559}
\expandafter\def\csname cv@g2.FT|audioseal_base|2s|P2|payload16|TPR_calibrated\endcsname{0.913}
\expandafter\def\csname cvlo@g2.FT|audioseal_base|2s|P2|payload16|TPR_calibrated\endcsname{87.7}
\expandafter\def\csname cvhi@g2.FT|audioseal_base|2s|P2|payload16|TPR_calibrated\endcsname{95.0}
\expandafter\def\csname cvn@g2.FT|audioseal_base|2s|P2|payload16|TPR_calibrated\endcsname{274}
\expandafter\def\csname cvd@g2.FT|audioseal_base|2s|P2|payload16|TPR_calibrated\endcsname{300}
\expandafter\def\csname cv@g2.FT|audioseal_base|2s|P2|presence|FPR_ub95\endcsname{0.00139}
\expandafter\def\csname cvn@g2.FT|audioseal_base|2s|P2|presence|FPR_ub95\endcsname{3}
\expandafter\def\csname cvd@g2.FT|audioseal_base|2s|P2|presence|FPR_ub95\endcsname{5{,}559}
\expandafter\def\csname cv@g2.FT|audioseal_base|2s|P2|presence|TPR_calibrated\endcsname{0.977}
\expandafter\def\csname cvlo@g2.FT|audioseal_base|2s|P2|presence|TPR_calibrated\endcsname{96.0}
\expandafter\def\csname cvhi@g2.FT|audioseal_base|2s|P2|presence|TPR_calibrated\endcsname{99.3}
\expandafter\def\csname cvn@g2.FT|audioseal_base|2s|P2|presence|TPR_calibrated\endcsname{293}
\expandafter\def\csname cvd@g2.FT|audioseal_base|2s|P2|presence|TPR_calibrated\endcsname{300}
\expandafter\def\csname cv@g2.FT|audioseal_base|2s|P3|TPR_default\endcsname{0.0467}
\expandafter\def\csname cvlo@g2.FT|audioseal_base|2s|P3|TPR_default\endcsname{2.4}
\expandafter\def\csname cvhi@g2.FT|audioseal_base|2s|P3|TPR_default\endcsname{7.0}
\expandafter\def\csname cvn@g2.FT|audioseal_base|2s|P3|TPR_default\endcsname{14}
\expandafter\def\csname cvd@g2.FT|audioseal_base|2s|P3|TPR_default\endcsname{300}
\expandafter\def\csname cv@g2.FT|audioseal_base|2s|P3|payload16|FPR_ub95\endcsname{0.00113}
\expandafter\def\csname cvn@g2.FT|audioseal_base|2s|P3|payload16|FPR_ub95\endcsname{2}
\expandafter\def\csname cvd@g2.FT|audioseal_base|2s|P3|payload16|FPR_ub95\endcsname{5{,}559}
\expandafter\def\csname cv@g2.FT|audioseal_base|2s|P3|payload16|TPR_calibrated\endcsname{0}
\expandafter\def\csname cvlo@g2.FT|audioseal_base|2s|P3|payload16|TPR_calibrated\endcsname{0.0}
\expandafter\def\csname cvhi@g2.FT|audioseal_base|2s|P3|payload16|TPR_calibrated\endcsname{0.0}
\expandafter\def\csname cvn@g2.FT|audioseal_base|2s|P3|payload16|TPR_calibrated\endcsname{0}
\expandafter\def\csname cvd@g2.FT|audioseal_base|2s|P3|payload16|TPR_calibrated\endcsname{300}
\expandafter\def\csname cv@g2.FT|audioseal_base|2s|P3|presence|FPR_ub95\endcsname{0.00213}
\expandafter\def\csname cvn@g2.FT|audioseal_base|2s|P3|presence|FPR_ub95\endcsname{6}
\expandafter\def\csname cvd@g2.FT|audioseal_base|2s|P3|presence|FPR_ub95\endcsname{5{,}559}
\expandafter\def\csname cv@g2.FT|audioseal_base|2s|P3|presence|TPR_calibrated\endcsname{0.627}
\expandafter\def\csname cvlo@g2.FT|audioseal_base|2s|P3|presence|TPR_calibrated\endcsname{56.0}
\expandafter\def\csname cvhi@g2.FT|audioseal_base|2s|P3|presence|TPR_calibrated\endcsname{69.1}
\expandafter\def\csname cvn@g2.FT|audioseal_base|2s|P3|presence|TPR_calibrated\endcsname{188}
\expandafter\def\csname cvd@g2.FT|audioseal_base|2s|P3|presence|TPR_calibrated\endcsname{300}
\expandafter\def\csname cv@g2.FT|audioseal_base|2s|P4a|TPR_default\endcsname{0}
\expandafter\def\csname cvlo@g2.FT|audioseal_base|2s|P4a|TPR_default\endcsname{0.0}
\expandafter\def\csname cvhi@g2.FT|audioseal_base|2s|P4a|TPR_default\endcsname{0.0}
\expandafter\def\csname cvn@g2.FT|audioseal_base|2s|P4a|TPR_default\endcsname{0}
\expandafter\def\csname cvd@g2.FT|audioseal_base|2s|P4a|TPR_default\endcsname{300}
\expandafter\def\csname cv@g2.FT|audioseal_base|2s|P4a|payload16|FPR_ub95\endcsname{0.000853}
\expandafter\def\csname cvn@g2.FT|audioseal_base|2s|P4a|payload16|FPR_ub95\endcsname{1}
\expandafter\def\csname cvd@g2.FT|audioseal_base|2s|P4a|payload16|FPR_ub95\endcsname{5{,}559}
\expandafter\def\csname cv@g2.FT|audioseal_base|2s|P4a|payload16|TPR_calibrated\endcsname{0}
\expandafter\def\csname cvlo@g2.FT|audioseal_base|2s|P4a|payload16|TPR_calibrated\endcsname{0.0}
\expandafter\def\csname cvhi@g2.FT|audioseal_base|2s|P4a|payload16|TPR_calibrated\endcsname{0.0}
\expandafter\def\csname cvn@g2.FT|audioseal_base|2s|P4a|payload16|TPR_calibrated\endcsname{0}
\expandafter\def\csname cvd@g2.FT|audioseal_base|2s|P4a|payload16|TPR_calibrated\endcsname{300}
\expandafter\def\csname cv@g2.FT|audioseal_base|2s|P4a|presence|FPR_ub95\endcsname{0.00236}
\expandafter\def\csname cvn@g2.FT|audioseal_base|2s|P4a|presence|FPR_ub95\endcsname{7}
\expandafter\def\csname cvd@g2.FT|audioseal_base|2s|P4a|presence|FPR_ub95\endcsname{5{,}559}
\expandafter\def\csname cv@g2.FT|audioseal_base|2s|P4a|presence|TPR_calibrated\endcsname{0.173}
\expandafter\def\csname cvlo@g2.FT|audioseal_base|2s|P4a|presence|TPR_calibrated\endcsname{12.2}
\expandafter\def\csname cvhi@g2.FT|audioseal_base|2s|P4a|presence|TPR_calibrated\endcsname{22.4}
\expandafter\def\csname cvn@g2.FT|audioseal_base|2s|P4a|presence|TPR_calibrated\endcsname{52}
\expandafter\def\csname cvd@g2.FT|audioseal_base|2s|P4a|presence|TPR_calibrated\endcsname{300}
\expandafter\def\csname cv@g2.FT|audioseal_base|5s|C0|TPR_default\endcsname{1}
\expandafter\def\csname cvlo@g2.FT|audioseal_base|5s|C0|TPR_default\endcsname{100.0}
\expandafter\def\csname cvhi@g2.FT|audioseal_base|5s|C0|TPR_default\endcsname{100.0}
\expandafter\def\csname cvn@g2.FT|audioseal_base|5s|C0|TPR_default\endcsname{300}
\expandafter\def\csname cvd@g2.FT|audioseal_base|5s|C0|TPR_default\endcsname{300}
\expandafter\def\csname cv@g2.FT|audioseal_base|5s|C0|payload16|FPR_ub95\endcsname{0.00139}
\expandafter\def\csname cvn@g2.FT|audioseal_base|5s|C0|payload16|FPR_ub95\endcsname{3}
\expandafter\def\csname cvd@g2.FT|audioseal_base|5s|C0|payload16|FPR_ub95\endcsname{5{,}559}
\expandafter\def\csname cv@g2.FT|audioseal_base|5s|C0|payload16|TPR_calibrated\endcsname{1}
\expandafter\def\csname cvlo@g2.FT|audioseal_base|5s|C0|payload16|TPR_calibrated\endcsname{100.0}
\expandafter\def\csname cvhi@g2.FT|audioseal_base|5s|C0|payload16|TPR_calibrated\endcsname{100.0}
\expandafter\def\csname cvn@g2.FT|audioseal_base|5s|C0|payload16|TPR_calibrated\endcsname{300}
\expandafter\def\csname cvd@g2.FT|audioseal_base|5s|C0|payload16|TPR_calibrated\endcsname{300}
\expandafter\def\csname cv@g2.FT|audioseal_base|5s|C0|presence|FPR_ub95\endcsname{0.00165}
\expandafter\def\csname cvn@g2.FT|audioseal_base|5s|C0|presence|FPR_ub95\endcsname{4}
\expandafter\def\csname cvd@g2.FT|audioseal_base|5s|C0|presence|FPR_ub95\endcsname{5{,}559}
\expandafter\def\csname cv@g2.FT|audioseal_base|5s|C0|presence|TPR_calibrated\endcsname{1}
\expandafter\def\csname cvlo@g2.FT|audioseal_base|5s|C0|presence|TPR_calibrated\endcsname{100.0}
\expandafter\def\csname cvhi@g2.FT|audioseal_base|5s|C0|presence|TPR_calibrated\endcsname{100.0}
\expandafter\def\csname cvn@g2.FT|audioseal_base|5s|C0|presence|TPR_calibrated\endcsname{300}
\expandafter\def\csname cvd@g2.FT|audioseal_base|5s|C0|presence|TPR_calibrated\endcsname{300}
\expandafter\def\csname cv@g2.FT|audioseal_base|5s|P1|TPR_default\endcsname{0.04}
\expandafter\def\csname cvlo@g2.FT|audioseal_base|5s|P1|TPR_default\endcsname{2.0}
\expandafter\def\csname cvhi@g2.FT|audioseal_base|5s|P1|TPR_default\endcsname{6.4}
\expandafter\def\csname cvn@g2.FT|audioseal_base|5s|P1|TPR_default\endcsname{12}
\expandafter\def\csname cvd@g2.FT|audioseal_base|5s|P1|TPR_default\endcsname{300}
\expandafter\def\csname cv@g2.FT|audioseal_base|5s|P1|payload16|FPR_ub95\endcsname{0.00113}
\expandafter\def\csname cvn@g2.FT|audioseal_base|5s|P1|payload16|FPR_ub95\endcsname{2}
\expandafter\def\csname cvd@g2.FT|audioseal_base|5s|P1|payload16|FPR_ub95\endcsname{5{,}559}
\expandafter\def\csname cv@g2.FT|audioseal_base|5s|P1|payload16|TPR_calibrated\endcsname{0.0033}
\expandafter\def\csname cvlo@g2.FT|audioseal_base|5s|P1|payload16|TPR_calibrated\endcsname{0.0}
\expandafter\def\csname cvhi@g2.FT|audioseal_base|5s|P1|payload16|TPR_calibrated\endcsname{1.0}
\expandafter\def\csname cvn@g2.FT|audioseal_base|5s|P1|payload16|TPR_calibrated\endcsname{1}
\expandafter\def\csname cvd@g2.FT|audioseal_base|5s|P1|payload16|TPR_calibrated\endcsname{300}
\expandafter\def\csname cv@g2.FT|audioseal_base|5s|P1|presence|FPR_ub95\endcsname{0.000853}
\expandafter\def\csname cvn@g2.FT|audioseal_base|5s|P1|presence|FPR_ub95\endcsname{1}
\expandafter\def\csname cvd@g2.FT|audioseal_base|5s|P1|presence|FPR_ub95\endcsname{5{,}559}
\expandafter\def\csname cv@g2.FT|audioseal_base|5s|P1|presence|TPR_calibrated\endcsname{0.457}
\expandafter\def\csname cvlo@g2.FT|audioseal_base|5s|P1|presence|TPR_calibrated\endcsname{37.7}
\expandafter\def\csname cvhi@g2.FT|audioseal_base|5s|P1|presence|TPR_calibrated\endcsname{53.7}
\expandafter\def\csname cvn@g2.FT|audioseal_base|5s|P1|presence|TPR_calibrated\endcsname{137}
\expandafter\def\csname cvd@g2.FT|audioseal_base|5s|P1|presence|TPR_calibrated\endcsname{300}
\expandafter\def\csname cv@g2.FT|audioseal_base|5s|P2|TPR_default\endcsname{0.303}
\expandafter\def\csname cvlo@g2.FT|audioseal_base|5s|P2|TPR_default\endcsname{24.5}
\expandafter\def\csname cvhi@g2.FT|audioseal_base|5s|P2|TPR_default\endcsname{36.5}
\expandafter\def\csname cvn@g2.FT|audioseal_base|5s|P2|TPR_default\endcsname{91}
\expandafter\def\csname cvd@g2.FT|audioseal_base|5s|P2|TPR_default\endcsname{300}
\expandafter\def\csname cv@g2.FT|audioseal_base|5s|P2|payload16|FPR_ub95\endcsname{0.000853}
\expandafter\def\csname cvn@g2.FT|audioseal_base|5s|P2|payload16|FPR_ub95\endcsname{1}
\expandafter\def\csname cvd@g2.FT|audioseal_base|5s|P2|payload16|FPR_ub95\endcsname{5{,}559}
\expandafter\def\csname cv@g2.FT|audioseal_base|5s|P2|payload16|TPR_calibrated\endcsname{0.97}
\expandafter\def\csname cvlo@g2.FT|audioseal_base|5s|P2|payload16|TPR_calibrated\endcsname{94.9}
\expandafter\def\csname cvhi@g2.FT|audioseal_base|5s|P2|payload16|TPR_calibrated\endcsname{98.7}
\expandafter\def\csname cvn@g2.FT|audioseal_base|5s|P2|payload16|TPR_calibrated\endcsname{291}
\expandafter\def\csname cvd@g2.FT|audioseal_base|5s|P2|payload16|TPR_calibrated\endcsname{300}
\expandafter\def\csname cv@g2.FT|audioseal_base|5s|P2|presence|FPR_ub95\endcsname{0.000853}
\expandafter\def\csname cvn@g2.FT|audioseal_base|5s|P2|presence|FPR_ub95\endcsname{1}
\expandafter\def\csname cvd@g2.FT|audioseal_base|5s|P2|presence|FPR_ub95\endcsname{5{,}559}
\expandafter\def\csname cv@g2.FT|audioseal_base|5s|P2|presence|TPR_calibrated\endcsname{0.983}
\expandafter\def\csname cvlo@g2.FT|audioseal_base|5s|P2|presence|TPR_calibrated\endcsname{96.7}
\expandafter\def\csname cvhi@g2.FT|audioseal_base|5s|P2|presence|TPR_calibrated\endcsname{99.7}
\expandafter\def\csname cvn@g2.FT|audioseal_base|5s|P2|presence|TPR_calibrated\endcsname{295}
\expandafter\def\csname cvd@g2.FT|audioseal_base|5s|P2|presence|TPR_calibrated\endcsname{300}
\expandafter\def\csname cv@g2.FT|audioseal_base|5s|P3|TPR_default\endcsname{0.0333}
\expandafter\def\csname cvlo@g2.FT|audioseal_base|5s|P3|TPR_default\endcsname{1.3}
\expandafter\def\csname cvhi@g2.FT|audioseal_base|5s|P3|TPR_default\endcsname{5.6}
\expandafter\def\csname cvn@g2.FT|audioseal_base|5s|P3|TPR_default\endcsname{10}
\expandafter\def\csname cvd@g2.FT|audioseal_base|5s|P3|TPR_default\endcsname{300}
\expandafter\def\csname cv@g2.FT|audioseal_base|5s|P3|payload16|FPR_ub95\endcsname{0.00139}
\expandafter\def\csname cvn@g2.FT|audioseal_base|5s|P3|payload16|FPR_ub95\endcsname{3}
\expandafter\def\csname cvd@g2.FT|audioseal_base|5s|P3|payload16|FPR_ub95\endcsname{5{,}559}
\expandafter\def\csname cv@g2.FT|audioseal_base|5s|P3|payload16|TPR_calibrated\endcsname{0}
\expandafter\def\csname cvlo@g2.FT|audioseal_base|5s|P3|payload16|TPR_calibrated\endcsname{0.0}
\expandafter\def\csname cvhi@g2.FT|audioseal_base|5s|P3|payload16|TPR_calibrated\endcsname{0.0}
\expandafter\def\csname cvn@g2.FT|audioseal_base|5s|P3|payload16|TPR_calibrated\endcsname{0}
\expandafter\def\csname cvd@g2.FT|audioseal_base|5s|P3|payload16|TPR_calibrated\endcsname{300}
\expandafter\def\csname cv@g2.FT|audioseal_base|5s|P3|presence|FPR_ub95\endcsname{0.00236}
\expandafter\def\csname cvn@g2.FT|audioseal_base|5s|P3|presence|FPR_ub95\endcsname{7}
\expandafter\def\csname cvd@g2.FT|audioseal_base|5s|P3|presence|FPR_ub95\endcsname{5{,}559}
\expandafter\def\csname cv@g2.FT|audioseal_base|5s|P3|presence|TPR_calibrated\endcsname{0.59}
\expandafter\def\csname cvlo@g2.FT|audioseal_base|5s|P3|presence|TPR_calibrated\endcsname{52.5}
\expandafter\def\csname cvhi@g2.FT|audioseal_base|5s|P3|presence|TPR_calibrated\endcsname{65.4}
\expandafter\def\csname cvn@g2.FT|audioseal_base|5s|P3|presence|TPR_calibrated\endcsname{177}
\expandafter\def\csname cvd@g2.FT|audioseal_base|5s|P3|presence|TPR_calibrated\endcsname{300}
\expandafter\def\csname cv@g2.FT|audioseal_base|5s|P4a|TPR_default\endcsname{0}
\expandafter\def\csname cvlo@g2.FT|audioseal_base|5s|P4a|TPR_default\endcsname{0.0}
\expandafter\def\csname cvhi@g2.FT|audioseal_base|5s|P4a|TPR_default\endcsname{0.0}
\expandafter\def\csname cvn@g2.FT|audioseal_base|5s|P4a|TPR_default\endcsname{0}
\expandafter\def\csname cvd@g2.FT|audioseal_base|5s|P4a|TPR_default\endcsname{300}
\expandafter\def\csname cv@g2.FT|audioseal_base|5s|P4a|payload16|FPR_ub95\endcsname{0.000853}
\expandafter\def\csname cvn@g2.FT|audioseal_base|5s|P4a|payload16|FPR_ub95\endcsname{1}
\expandafter\def\csname cvd@g2.FT|audioseal_base|5s|P4a|payload16|FPR_ub95\endcsname{5{,}559}
\expandafter\def\csname cv@g2.FT|audioseal_base|5s|P4a|payload16|TPR_calibrated\endcsname{0}
\expandafter\def\csname cvlo@g2.FT|audioseal_base|5s|P4a|payload16|TPR_calibrated\endcsname{0.0}
\expandafter\def\csname cvhi@g2.FT|audioseal_base|5s|P4a|payload16|TPR_calibrated\endcsname{0.0}
\expandafter\def\csname cvn@g2.FT|audioseal_base|5s|P4a|payload16|TPR_calibrated\endcsname{0}
\expandafter\def\csname cvd@g2.FT|audioseal_base|5s|P4a|payload16|TPR_calibrated\endcsname{300}
\expandafter\def\csname cv@g2.FT|audioseal_base|5s|P4a|presence|FPR_ub95\endcsname{0.00282}
\expandafter\def\csname cvn@g2.FT|audioseal_base|5s|P4a|presence|FPR_ub95\endcsname{9}
\expandafter\def\csname cvd@g2.FT|audioseal_base|5s|P4a|presence|FPR_ub95\endcsname{5{,}559}
\expandafter\def\csname cv@g2.FT|audioseal_base|5s|P4a|presence|TPR_calibrated\endcsname{0.15}
\expandafter\def\csname cvlo@g2.FT|audioseal_base|5s|P4a|presence|TPR_calibrated\endcsname{10.8}
\expandafter\def\csname cvhi@g2.FT|audioseal_base|5s|P4a|presence|TPR_calibrated\endcsname{19.3}
\expandafter\def\csname cvn@g2.FT|audioseal_base|5s|P4a|presence|TPR_calibrated\endcsname{45}
\expandafter\def\csname cvd@g2.FT|audioseal_base|5s|P4a|presence|TPR_calibrated\endcsname{300}
\expandafter\def\csname cv@g2.FT|audioseal_streaming|2s|C0|TPR_default\endcsname{1}
\expandafter\def\csname cvlo@g2.FT|audioseal_streaming|2s|C0|TPR_default\endcsname{100.0}
\expandafter\def\csname cvhi@g2.FT|audioseal_streaming|2s|C0|TPR_default\endcsname{100.0}
\expandafter\def\csname cvn@g2.FT|audioseal_streaming|2s|C0|TPR_default\endcsname{300}
\expandafter\def\csname cvd@g2.FT|audioseal_streaming|2s|C0|TPR_default\endcsname{300}
\expandafter\def\csname cv@g2.FT|audioseal_streaming|2s|C0|payload16|FPR_ub95\endcsname{0.00113}
\expandafter\def\csname cvn@g2.FT|audioseal_streaming|2s|C0|payload16|FPR_ub95\endcsname{2}
\expandafter\def\csname cvd@g2.FT|audioseal_streaming|2s|C0|payload16|FPR_ub95\endcsname{5{,}559}
\expandafter\def\csname cv@g2.FT|audioseal_streaming|2s|C0|payload16|TPR_calibrated\endcsname{1}
\expandafter\def\csname cvlo@g2.FT|audioseal_streaming|2s|C0|payload16|TPR_calibrated\endcsname{100.0}
\expandafter\def\csname cvhi@g2.FT|audioseal_streaming|2s|C0|payload16|TPR_calibrated\endcsname{100.0}
\expandafter\def\csname cvn@g2.FT|audioseal_streaming|2s|C0|payload16|TPR_calibrated\endcsname{300}
\expandafter\def\csname cvd@g2.FT|audioseal_streaming|2s|C0|payload16|TPR_calibrated\endcsname{300}
\expandafter\def\csname cv@g2.FT|audioseal_streaming|2s|C0|presence|FPR_ub95\endcsname{0.00213}
\expandafter\def\csname cvn@g2.FT|audioseal_streaming|2s|C0|presence|FPR_ub95\endcsname{6}
\expandafter\def\csname cvd@g2.FT|audioseal_streaming|2s|C0|presence|FPR_ub95\endcsname{5{,}559}
\expandafter\def\csname cv@g2.FT|audioseal_streaming|2s|C0|presence|TPR_calibrated\endcsname{1}
\expandafter\def\csname cvlo@g2.FT|audioseal_streaming|2s|C0|presence|TPR_calibrated\endcsname{100.0}
\expandafter\def\csname cvhi@g2.FT|audioseal_streaming|2s|C0|presence|TPR_calibrated\endcsname{100.0}
\expandafter\def\csname cvn@g2.FT|audioseal_streaming|2s|C0|presence|TPR_calibrated\endcsname{300}
\expandafter\def\csname cvd@g2.FT|audioseal_streaming|2s|C0|presence|TPR_calibrated\endcsname{300}
\expandafter\def\csname cv@g2.FT|audioseal_streaming|2s|P1|TPR_default\endcsname{0}
\expandafter\def\csname cvlo@g2.FT|audioseal_streaming|2s|P1|TPR_default\endcsname{0.0}
\expandafter\def\csname cvhi@g2.FT|audioseal_streaming|2s|P1|TPR_default\endcsname{0.0}
\expandafter\def\csname cvn@g2.FT|audioseal_streaming|2s|P1|TPR_default\endcsname{0}
\expandafter\def\csname cvd@g2.FT|audioseal_streaming|2s|P1|TPR_default\endcsname{300}
\expandafter\def\csname cv@g2.FT|audioseal_streaming|2s|P1|payload16|FPR_ub95\endcsname{0.000853}
\expandafter\def\csname cvn@g2.FT|audioseal_streaming|2s|P1|payload16|FPR_ub95\endcsname{1}
\expandafter\def\csname cvd@g2.FT|audioseal_streaming|2s|P1|payload16|FPR_ub95\endcsname{5{,}559}
\expandafter\def\csname cv@g2.FT|audioseal_streaming|2s|P1|payload16|TPR_calibrated\endcsname{0.0033}
\expandafter\def\csname cvlo@g2.FT|audioseal_streaming|2s|P1|payload16|TPR_calibrated\endcsname{0.0}
\expandafter\def\csname cvhi@g2.FT|audioseal_streaming|2s|P1|payload16|TPR_calibrated\endcsname{1.0}
\expandafter\def\csname cvn@g2.FT|audioseal_streaming|2s|P1|payload16|TPR_calibrated\endcsname{1}
\expandafter\def\csname cvd@g2.FT|audioseal_streaming|2s|P1|payload16|TPR_calibrated\endcsname{300}
\expandafter\def\csname cv@g2.FT|audioseal_streaming|2s|P1|presence|FPR_ub95\endcsname{0.00213}
\expandafter\def\csname cvn@g2.FT|audioseal_streaming|2s|P1|presence|FPR_ub95\endcsname{6}
\expandafter\def\csname cvd@g2.FT|audioseal_streaming|2s|P1|presence|FPR_ub95\endcsname{5{,}559}
\expandafter\def\csname cv@g2.FT|audioseal_streaming|2s|P1|presence|TPR_calibrated\endcsname{0.0133}
\expandafter\def\csname cvlo@g2.FT|audioseal_streaming|2s|P1|presence|TPR_calibrated\endcsname{0.0}
\expandafter\def\csname cvhi@g2.FT|audioseal_streaming|2s|P1|presence|TPR_calibrated\endcsname{3.3}
\expandafter\def\csname cvn@g2.FT|audioseal_streaming|2s|P1|presence|TPR_calibrated\endcsname{4}
\expandafter\def\csname cvd@g2.FT|audioseal_streaming|2s|P1|presence|TPR_calibrated\endcsname{300}
\expandafter\def\csname cv@g2.FT|audioseal_streaming|2s|P2|TPR_default\endcsname{0.787}
\expandafter\def\csname cvlo@g2.FT|audioseal_streaming|2s|P2|TPR_default\endcsname{72.5}
\expandafter\def\csname cvhi@g2.FT|audioseal_streaming|2s|P2|TPR_default\endcsname{84.6}
\expandafter\def\csname cvn@g2.FT|audioseal_streaming|2s|P2|TPR_default\endcsname{236}
\expandafter\def\csname cvd@g2.FT|audioseal_streaming|2s|P2|TPR_default\endcsname{300}
\expandafter\def\csname cv@g2.FT|audioseal_streaming|2s|P2|payload16|FPR_ub95\endcsname{0.000539}
\expandafter\def\csname cvn@g2.FT|audioseal_streaming|2s|P2|payload16|FPR_ub95\endcsname{0}
\expandafter\def\csname cvd@g2.FT|audioseal_streaming|2s|P2|payload16|FPR_ub95\endcsname{5{,}559}
\expandafter\def\csname cv@g2.FT|audioseal_streaming|2s|P2|payload16|TPR_calibrated\endcsname{0.507}
\expandafter\def\csname cvlo@g2.FT|audioseal_streaming|2s|P2|payload16|TPR_calibrated\endcsname{43.3}
\expandafter\def\csname cvhi@g2.FT|audioseal_streaming|2s|P2|payload16|TPR_calibrated\endcsname{57.9}
\expandafter\def\csname cvn@g2.FT|audioseal_streaming|2s|P2|payload16|TPR_calibrated\endcsname{152}
\expandafter\def\csname cvd@g2.FT|audioseal_streaming|2s|P2|payload16|TPR_calibrated\endcsname{300}
\expandafter\def\csname cv@g2.FT|audioseal_streaming|2s|P2|presence|FPR_ub95\endcsname{0.000853}
\expandafter\def\csname cvn@g2.FT|audioseal_streaming|2s|P2|presence|FPR_ub95\endcsname{1}
\expandafter\def\csname cvd@g2.FT|audioseal_streaming|2s|P2|presence|FPR_ub95\endcsname{5{,}559}
\expandafter\def\csname cv@g2.FT|audioseal_streaming|2s|P2|presence|TPR_calibrated\endcsname{0.883}
\expandafter\def\csname cvlo@g2.FT|audioseal_streaming|2s|P2|presence|TPR_calibrated\endcsname{83.2}
\expandafter\def\csname cvhi@g2.FT|audioseal_streaming|2s|P2|presence|TPR_calibrated\endcsname{92.9}
\expandafter\def\csname cvn@g2.FT|audioseal_streaming|2s|P2|presence|TPR_calibrated\endcsname{265}
\expandafter\def\csname cvd@g2.FT|audioseal_streaming|2s|P2|presence|TPR_calibrated\endcsname{300}
\expandafter\def\csname cv@g2.FT|audioseal_streaming|2s|P3|TPR_default\endcsname{0}
\expandafter\def\csname cvlo@g2.FT|audioseal_streaming|2s|P3|TPR_default\endcsname{0.0}
\expandafter\def\csname cvhi@g2.FT|audioseal_streaming|2s|P3|TPR_default\endcsname{0.0}
\expandafter\def\csname cvn@g2.FT|audioseal_streaming|2s|P3|TPR_default\endcsname{0}
\expandafter\def\csname cvd@g2.FT|audioseal_streaming|2s|P3|TPR_default\endcsname{300}
\expandafter\def\csname cv@g2.FT|audioseal_streaming|2s|P3|payload16|FPR_ub95\endcsname{0.000853}
\expandafter\def\csname cvn@g2.FT|audioseal_streaming|2s|P3|payload16|FPR_ub95\endcsname{1}
\expandafter\def\csname cvd@g2.FT|audioseal_streaming|2s|P3|payload16|FPR_ub95\endcsname{5{,}559}
\expandafter\def\csname cv@g2.FT|audioseal_streaming|2s|P3|payload16|TPR_calibrated\endcsname{0}
\expandafter\def\csname cvlo@g2.FT|audioseal_streaming|2s|P3|payload16|TPR_calibrated\endcsname{0.0}
\expandafter\def\csname cvhi@g2.FT|audioseal_streaming|2s|P3|payload16|TPR_calibrated\endcsname{0.0}
\expandafter\def\csname cvn@g2.FT|audioseal_streaming|2s|P3|payload16|TPR_calibrated\endcsname{0}
\expandafter\def\csname cvd@g2.FT|audioseal_streaming|2s|P3|payload16|TPR_calibrated\endcsname{300}
\expandafter\def\csname cv@g2.FT|audioseal_streaming|2s|P3|presence|FPR_ub95\endcsname{0.000853}
\expandafter\def\csname cvn@g2.FT|audioseal_streaming|2s|P3|presence|FPR_ub95\endcsname{1}
\expandafter\def\csname cvd@g2.FT|audioseal_streaming|2s|P3|presence|FPR_ub95\endcsname{5{,}559}
\expandafter\def\csname cv@g2.FT|audioseal_streaming|2s|P3|presence|TPR_calibrated\endcsname{0}
\expandafter\def\csname cvlo@g2.FT|audioseal_streaming|2s|P3|presence|TPR_calibrated\endcsname{0.0}
\expandafter\def\csname cvhi@g2.FT|audioseal_streaming|2s|P3|presence|TPR_calibrated\endcsname{0.0}
\expandafter\def\csname cvn@g2.FT|audioseal_streaming|2s|P3|presence|TPR_calibrated\endcsname{0}
\expandafter\def\csname cvd@g2.FT|audioseal_streaming|2s|P3|presence|TPR_calibrated\endcsname{300}
\expandafter\def\csname cv@g2.FT|audioseal_streaming|2s|P4a|TPR_default\endcsname{0}
\expandafter\def\csname cvlo@g2.FT|audioseal_streaming|2s|P4a|TPR_default\endcsname{0.0}
\expandafter\def\csname cvhi@g2.FT|audioseal_streaming|2s|P4a|TPR_default\endcsname{0.0}
\expandafter\def\csname cvn@g2.FT|audioseal_streaming|2s|P4a|TPR_default\endcsname{0}
\expandafter\def\csname cvd@g2.FT|audioseal_streaming|2s|P4a|TPR_default\endcsname{300}
\expandafter\def\csname cv@g2.FT|audioseal_streaming|2s|P4a|payload16|FPR_ub95\endcsname{0.00139}
\expandafter\def\csname cvn@g2.FT|audioseal_streaming|2s|P4a|payload16|FPR_ub95\endcsname{3}
\expandafter\def\csname cvd@g2.FT|audioseal_streaming|2s|P4a|payload16|FPR_ub95\endcsname{5{,}559}
\expandafter\def\csname cv@g2.FT|audioseal_streaming|2s|P4a|payload16|TPR_calibrated\endcsname{0}
\expandafter\def\csname cvlo@g2.FT|audioseal_streaming|2s|P4a|payload16|TPR_calibrated\endcsname{0.0}
\expandafter\def\csname cvhi@g2.FT|audioseal_streaming|2s|P4a|payload16|TPR_calibrated\endcsname{0.0}
\expandafter\def\csname cvn@g2.FT|audioseal_streaming|2s|P4a|payload16|TPR_calibrated\endcsname{0}
\expandafter\def\csname cvd@g2.FT|audioseal_streaming|2s|P4a|payload16|TPR_calibrated\endcsname{300}
\expandafter\def\csname cv@g2.FT|audioseal_streaming|2s|P4a|presence|FPR_ub95\endcsname{0.000539}
\expandafter\def\csname cvn@g2.FT|audioseal_streaming|2s|P4a|presence|FPR_ub95\endcsname{0}
\expandafter\def\csname cvd@g2.FT|audioseal_streaming|2s|P4a|presence|FPR_ub95\endcsname{5{,}559}
\expandafter\def\csname cv@g2.FT|audioseal_streaming|2s|P4a|presence|TPR_calibrated\endcsname{0}
\expandafter\def\csname cvlo@g2.FT|audioseal_streaming|2s|P4a|presence|TPR_calibrated\endcsname{0.0}
\expandafter\def\csname cvhi@g2.FT|audioseal_streaming|2s|P4a|presence|TPR_calibrated\endcsname{0.0}
\expandafter\def\csname cvn@g2.FT|audioseal_streaming|2s|P4a|presence|TPR_calibrated\endcsname{0}
\expandafter\def\csname cvd@g2.FT|audioseal_streaming|2s|P4a|presence|TPR_calibrated\endcsname{300}
\expandafter\def\csname cv@g2.FT|audioseal_streaming|5s|C0|TPR_default\endcsname{1}
\expandafter\def\csname cvlo@g2.FT|audioseal_streaming|5s|C0|TPR_default\endcsname{100.0}
\expandafter\def\csname cvhi@g2.FT|audioseal_streaming|5s|C0|TPR_default\endcsname{100.0}
\expandafter\def\csname cvn@g2.FT|audioseal_streaming|5s|C0|TPR_default\endcsname{300}
\expandafter\def\csname cvd@g2.FT|audioseal_streaming|5s|C0|TPR_default\endcsname{300}
\expandafter\def\csname cv@g2.FT|audioseal_streaming|5s|C0|payload16|FPR_ub95\endcsname{0.000539}
\expandafter\def\csname cvn@g2.FT|audioseal_streaming|5s|C0|payload16|FPR_ub95\endcsname{0}
\expandafter\def\csname cvd@g2.FT|audioseal_streaming|5s|C0|payload16|FPR_ub95\endcsname{5{,}559}
\expandafter\def\csname cv@g2.FT|audioseal_streaming|5s|C0|payload16|TPR_calibrated\endcsname{1}
\expandafter\def\csname cvlo@g2.FT|audioseal_streaming|5s|C0|payload16|TPR_calibrated\endcsname{100.0}
\expandafter\def\csname cvhi@g2.FT|audioseal_streaming|5s|C0|payload16|TPR_calibrated\endcsname{100.0}
\expandafter\def\csname cvn@g2.FT|audioseal_streaming|5s|C0|payload16|TPR_calibrated\endcsname{300}
\expandafter\def\csname cvd@g2.FT|audioseal_streaming|5s|C0|payload16|TPR_calibrated\endcsname{300}
\expandafter\def\csname cv@g2.FT|audioseal_streaming|5s|C0|presence|FPR_ub95\endcsname{0.00139}
\expandafter\def\csname cvn@g2.FT|audioseal_streaming|5s|C0|presence|FPR_ub95\endcsname{3}
\expandafter\def\csname cvd@g2.FT|audioseal_streaming|5s|C0|presence|FPR_ub95\endcsname{5{,}559}
\expandafter\def\csname cv@g2.FT|audioseal_streaming|5s|C0|presence|TPR_calibrated\endcsname{1}
\expandafter\def\csname cvlo@g2.FT|audioseal_streaming|5s|C0|presence|TPR_calibrated\endcsname{100.0}
\expandafter\def\csname cvhi@g2.FT|audioseal_streaming|5s|C0|presence|TPR_calibrated\endcsname{100.0}
\expandafter\def\csname cvn@g2.FT|audioseal_streaming|5s|C0|presence|TPR_calibrated\endcsname{300}
\expandafter\def\csname cvd@g2.FT|audioseal_streaming|5s|C0|presence|TPR_calibrated\endcsname{300}
\expandafter\def\csname cv@g2.FT|audioseal_streaming|5s|P1|TPR_default\endcsname{0}
\expandafter\def\csname cvlo@g2.FT|audioseal_streaming|5s|P1|TPR_default\endcsname{0.0}
\expandafter\def\csname cvhi@g2.FT|audioseal_streaming|5s|P1|TPR_default\endcsname{0.0}
\expandafter\def\csname cvn@g2.FT|audioseal_streaming|5s|P1|TPR_default\endcsname{0}
\expandafter\def\csname cvd@g2.FT|audioseal_streaming|5s|P1|TPR_default\endcsname{300}
\expandafter\def\csname cv@g2.FT|audioseal_streaming|5s|P1|payload16|FPR_ub95\endcsname{0.000853}
\expandafter\def\csname cvn@g2.FT|audioseal_streaming|5s|P1|payload16|FPR_ub95\endcsname{1}
\expandafter\def\csname cvd@g2.FT|audioseal_streaming|5s|P1|payload16|FPR_ub95\endcsname{5{,}559}
\expandafter\def\csname cv@g2.FT|audioseal_streaming|5s|P1|payload16|TPR_calibrated\endcsname{0.0033}
\expandafter\def\csname cvlo@g2.FT|audioseal_streaming|5s|P1|payload16|TPR_calibrated\endcsname{0.0}
\expandafter\def\csname cvhi@g2.FT|audioseal_streaming|5s|P1|payload16|TPR_calibrated\endcsname{1.0}
\expandafter\def\csname cvn@g2.FT|audioseal_streaming|5s|P1|payload16|TPR_calibrated\endcsname{1}
\expandafter\def\csname cvd@g2.FT|audioseal_streaming|5s|P1|payload16|TPR_calibrated\endcsname{300}
\expandafter\def\csname cv@g2.FT|audioseal_streaming|5s|P1|presence|FPR_ub95\endcsname{0.00236}
\expandafter\def\csname cvn@g2.FT|audioseal_streaming|5s|P1|presence|FPR_ub95\endcsname{7}
\expandafter\def\csname cvd@g2.FT|audioseal_streaming|5s|P1|presence|FPR_ub95\endcsname{5{,}559}
\expandafter\def\csname cv@g2.FT|audioseal_streaming|5s|P1|presence|TPR_calibrated\endcsname{0.0167}
\expandafter\def\csname cvlo@g2.FT|audioseal_streaming|5s|P1|presence|TPR_calibrated\endcsname{0.3}
\expandafter\def\csname cvhi@g2.FT|audioseal_streaming|5s|P1|presence|TPR_calibrated\endcsname{3.3}
\expandafter\def\csname cvn@g2.FT|audioseal_streaming|5s|P1|presence|TPR_calibrated\endcsname{5}
\expandafter\def\csname cvd@g2.FT|audioseal_streaming|5s|P1|presence|TPR_calibrated\endcsname{300}
\expandafter\def\csname cv@g2.FT|audioseal_streaming|5s|P2|TPR_default\endcsname{0.92}
\expandafter\def\csname cvlo@g2.FT|audioseal_streaming|5s|P2|TPR_default\endcsname{88.0}
\expandafter\def\csname cvhi@g2.FT|audioseal_streaming|5s|P2|TPR_default\endcsname{95.7}
\expandafter\def\csname cvn@g2.FT|audioseal_streaming|5s|P2|TPR_default\endcsname{276}
\expandafter\def\csname cvd@g2.FT|audioseal_streaming|5s|P2|TPR_default\endcsname{300}
\expandafter\def\csname cv@g2.FT|audioseal_streaming|5s|P2|payload16|FPR_ub95\endcsname{0.000539}
\expandafter\def\csname cvn@g2.FT|audioseal_streaming|5s|P2|payload16|FPR_ub95\endcsname{0}
\expandafter\def\csname cvd@g2.FT|audioseal_streaming|5s|P2|payload16|FPR_ub95\endcsname{5{,}559}
\expandafter\def\csname cv@g2.FT|audioseal_streaming|5s|P2|payload16|TPR_calibrated\endcsname{0.647}
\expandafter\def\csname cvlo@g2.FT|audioseal_streaming|5s|P2|payload16|TPR_calibrated\endcsname{58.2}
\expandafter\def\csname cvhi@g2.FT|audioseal_streaming|5s|P2|payload16|TPR_calibrated\endcsname{70.7}
\expandafter\def\csname cvn@g2.FT|audioseal_streaming|5s|P2|payload16|TPR_calibrated\endcsname{194}
\expandafter\def\csname cvd@g2.FT|audioseal_streaming|5s|P2|payload16|TPR_calibrated\endcsname{300}
\expandafter\def\csname cv@g2.FT|audioseal_streaming|5s|P2|presence|FPR_ub95\endcsname{0.000853}
\expandafter\def\csname cvn@g2.FT|audioseal_streaming|5s|P2|presence|FPR_ub95\endcsname{1}
\expandafter\def\csname cvd@g2.FT|audioseal_streaming|5s|P2|presence|FPR_ub95\endcsname{5{,}559}
\expandafter\def\csname cv@g2.FT|audioseal_streaming|5s|P2|presence|TPR_calibrated\endcsname{1}
\expandafter\def\csname cvlo@g2.FT|audioseal_streaming|5s|P2|presence|TPR_calibrated\endcsname{100.0}
\expandafter\def\csname cvhi@g2.FT|audioseal_streaming|5s|P2|presence|TPR_calibrated\endcsname{100.0}
\expandafter\def\csname cvn@g2.FT|audioseal_streaming|5s|P2|presence|TPR_calibrated\endcsname{300}
\expandafter\def\csname cvd@g2.FT|audioseal_streaming|5s|P2|presence|TPR_calibrated\endcsname{300}
\expandafter\def\csname cv@g2.FT|audioseal_streaming|5s|P3|TPR_default\endcsname{0}
\expandafter\def\csname cvlo@g2.FT|audioseal_streaming|5s|P3|TPR_default\endcsname{0.0}
\expandafter\def\csname cvhi@g2.FT|audioseal_streaming|5s|P3|TPR_default\endcsname{0.0}
\expandafter\def\csname cvn@g2.FT|audioseal_streaming|5s|P3|TPR_default\endcsname{0}
\expandafter\def\csname cvd@g2.FT|audioseal_streaming|5s|P3|TPR_default\endcsname{300}
\expandafter\def\csname cv@g2.FT|audioseal_streaming|5s|P3|payload16|FPR_ub95\endcsname{0.00139}
\expandafter\def\csname cvn@g2.FT|audioseal_streaming|5s|P3|payload16|FPR_ub95\endcsname{3}
\expandafter\def\csname cvd@g2.FT|audioseal_streaming|5s|P3|payload16|FPR_ub95\endcsname{5{,}559}
\expandafter\def\csname cv@g2.FT|audioseal_streaming|5s|P3|payload16|TPR_calibrated\endcsname{0}
\expandafter\def\csname cvlo@g2.FT|audioseal_streaming|5s|P3|payload16|TPR_calibrated\endcsname{0.0}
\expandafter\def\csname cvhi@g2.FT|audioseal_streaming|5s|P3|payload16|TPR_calibrated\endcsname{0.0}
\expandafter\def\csname cvn@g2.FT|audioseal_streaming|5s|P3|payload16|TPR_calibrated\endcsname{0}
\expandafter\def\csname cvd@g2.FT|audioseal_streaming|5s|P3|payload16|TPR_calibrated\endcsname{300}
\expandafter\def\csname cv@g2.FT|audioseal_streaming|5s|P3|presence|FPR_ub95\endcsname{0.00165}
\expandafter\def\csname cvn@g2.FT|audioseal_streaming|5s|P3|presence|FPR_ub95\endcsname{4}
\expandafter\def\csname cvd@g2.FT|audioseal_streaming|5s|P3|presence|FPR_ub95\endcsname{5{,}559}
\expandafter\def\csname cv@g2.FT|audioseal_streaming|5s|P3|presence|TPR_calibrated\endcsname{0}
\expandafter\def\csname cvlo@g2.FT|audioseal_streaming|5s|P3|presence|TPR_calibrated\endcsname{0.0}
\expandafter\def\csname cvhi@g2.FT|audioseal_streaming|5s|P3|presence|TPR_calibrated\endcsname{0.0}
\expandafter\def\csname cvn@g2.FT|audioseal_streaming|5s|P3|presence|TPR_calibrated\endcsname{0}
\expandafter\def\csname cvd@g2.FT|audioseal_streaming|5s|P3|presence|TPR_calibrated\endcsname{300}
\expandafter\def\csname cv@g2.FT|audioseal_streaming|5s|P4a|TPR_default\endcsname{0}
\expandafter\def\csname cvlo@g2.FT|audioseal_streaming|5s|P4a|TPR_default\endcsname{0.0}
\expandafter\def\csname cvhi@g2.FT|audioseal_streaming|5s|P4a|TPR_default\endcsname{0.0}
\expandafter\def\csname cvn@g2.FT|audioseal_streaming|5s|P4a|TPR_default\endcsname{0}
\expandafter\def\csname cvd@g2.FT|audioseal_streaming|5s|P4a|TPR_default\endcsname{300}
\expandafter\def\csname cv@g2.FT|audioseal_streaming|5s|P4a|payload16|FPR_ub95\endcsname{0.00139}
\expandafter\def\csname cvn@g2.FT|audioseal_streaming|5s|P4a|payload16|FPR_ub95\endcsname{3}
\expandafter\def\csname cvd@g2.FT|audioseal_streaming|5s|P4a|payload16|FPR_ub95\endcsname{5{,}559}
\expandafter\def\csname cv@g2.FT|audioseal_streaming|5s|P4a|payload16|TPR_calibrated\endcsname{0}
\expandafter\def\csname cvlo@g2.FT|audioseal_streaming|5s|P4a|payload16|TPR_calibrated\endcsname{0.0}
\expandafter\def\csname cvhi@g2.FT|audioseal_streaming|5s|P4a|payload16|TPR_calibrated\endcsname{0.0}
\expandafter\def\csname cvn@g2.FT|audioseal_streaming|5s|P4a|payload16|TPR_calibrated\endcsname{0}
\expandafter\def\csname cvd@g2.FT|audioseal_streaming|5s|P4a|payload16|TPR_calibrated\endcsname{300}
\expandafter\def\csname cv@g2.FT|audioseal_streaming|5s|P4a|presence|FPR_ub95\endcsname{0.000853}
\expandafter\def\csname cvn@g2.FT|audioseal_streaming|5s|P4a|presence|FPR_ub95\endcsname{1}
\expandafter\def\csname cvd@g2.FT|audioseal_streaming|5s|P4a|presence|FPR_ub95\endcsname{5{,}559}
\expandafter\def\csname cv@g2.FT|audioseal_streaming|5s|P4a|presence|TPR_calibrated\endcsname{0}
\expandafter\def\csname cvlo@g2.FT|audioseal_streaming|5s|P4a|presence|TPR_calibrated\endcsname{0.0}
\expandafter\def\csname cvhi@g2.FT|audioseal_streaming|5s|P4a|presence|TPR_calibrated\endcsname{0.0}
\expandafter\def\csname cvn@g2.FT|audioseal_streaming|5s|P4a|presence|TPR_calibrated\endcsname{0}
\expandafter\def\csname cvd@g2.FT|audioseal_streaming|5s|P4a|presence|TPR_calibrated\endcsname{300}
\expandafter\def\csname cv@g2.FT|aware|2s|C0|TPR_default\endcsname{0.89}
\expandafter\def\csname cvlo@g2.FT|aware|2s|C0|TPR_default\endcsname{84.5}
\expandafter\def\csname cvhi@g2.FT|aware|2s|C0|TPR_default\endcsname{93.4}
\expandafter\def\csname cvn@g2.FT|aware|2s|C0|TPR_default\endcsname{267}
\expandafter\def\csname cvd@g2.FT|aware|2s|C0|TPR_default\endcsname{300}
\expandafter\def\csname cv@g2.FT|aware|2s|C0|payload20|FPR_ub95\endcsname{0.000539}
\expandafter\def\csname cvn@g2.FT|aware|2s|C0|payload20|FPR_ub95\endcsname{0}
\expandafter\def\csname cvd@g2.FT|aware|2s|C0|payload20|FPR_ub95\endcsname{5{,}559}
\expandafter\def\csname cv@g2.FT|aware|2s|C0|payload20|TPR_calibrated\endcsname{0.837}
\expandafter\def\csname cvlo@g2.FT|aware|2s|C0|payload20|TPR_calibrated\endcsname{78.8}
\expandafter\def\csname cvhi@g2.FT|aware|2s|C0|payload20|TPR_calibrated\endcsname{88.4}
\expandafter\def\csname cvn@g2.FT|aware|2s|C0|payload20|TPR_calibrated\endcsname{251}
\expandafter\def\csname cvd@g2.FT|aware|2s|C0|payload20|TPR_calibrated\endcsname{300}
\expandafter\def\csname cv@g2.FT|aware|2s|C0|presence|FPR_ub95\endcsname{0.00305}
\expandafter\def\csname cvn@g2.FT|aware|2s|C0|presence|FPR_ub95\endcsname{10}
\expandafter\def\csname cvd@g2.FT|aware|2s|C0|presence|FPR_ub95\endcsname{5{,}559}
\expandafter\def\csname cv@g2.FT|aware|2s|C0|presence|TPR_calibrated\endcsname{0.853}
\expandafter\def\csname cvlo@g2.FT|aware|2s|C0|presence|TPR_calibrated\endcsname{80.5}
\expandafter\def\csname cvhi@g2.FT|aware|2s|C0|presence|TPR_calibrated\endcsname{90.1}
\expandafter\def\csname cvn@g2.FT|aware|2s|C0|presence|TPR_calibrated\endcsname{256}
\expandafter\def\csname cvd@g2.FT|aware|2s|C0|presence|TPR_calibrated\endcsname{300}
\expandafter\def\csname cv@g2.FT|aware|2s|P1|TPR_default\endcsname{0.263}
\expandafter\def\csname cvlo@g2.FT|aware|2s|P1|TPR_default\endcsname{21.1}
\expandafter\def\csname cvhi@g2.FT|aware|2s|P1|TPR_default\endcsname{31.8}
\expandafter\def\csname cvn@g2.FT|aware|2s|P1|TPR_default\endcsname{79}
\expandafter\def\csname cvd@g2.FT|aware|2s|P1|TPR_default\endcsname{300}
\expandafter\def\csname cv@g2.FT|aware|2s|P1|payload20|FPR_ub95\endcsname{0.000853}
\expandafter\def\csname cvn@g2.FT|aware|2s|P1|payload20|FPR_ub95\endcsname{1}
\expandafter\def\csname cvd@g2.FT|aware|2s|P1|payload20|FPR_ub95\endcsname{5{,}559}
\expandafter\def\csname cv@g2.FT|aware|2s|P1|payload20|TPR_calibrated\endcsname{0.207}
\expandafter\def\csname cvlo@g2.FT|aware|2s|P1|payload20|TPR_calibrated\endcsname{15.9}
\expandafter\def\csname cvhi@g2.FT|aware|2s|P1|payload20|TPR_calibrated\endcsname{25.8}
\expandafter\def\csname cvn@g2.FT|aware|2s|P1|payload20|TPR_calibrated\endcsname{62}
\expandafter\def\csname cvd@g2.FT|aware|2s|P1|payload20|TPR_calibrated\endcsname{300}
\expandafter\def\csname cv@g2.FT|aware|2s|P1|presence|FPR_ub95\endcsname{0.00393}
\expandafter\def\csname cvn@g2.FT|aware|2s|P1|presence|FPR_ub95\endcsname{14}
\expandafter\def\csname cvd@g2.FT|aware|2s|P1|presence|FPR_ub95\endcsname{5{,}559}
\expandafter\def\csname cv@g2.FT|aware|2s|P1|presence|TPR_calibrated\endcsname{0.127}
\expandafter\def\csname cvlo@g2.FT|aware|2s|P1|presence|TPR_calibrated\endcsname{8.9}
\expandafter\def\csname cvhi@g2.FT|aware|2s|P1|presence|TPR_calibrated\endcsname{16.8}
\expandafter\def\csname cvn@g2.FT|aware|2s|P1|presence|TPR_calibrated\endcsname{38}
\expandafter\def\csname cvd@g2.FT|aware|2s|P1|presence|TPR_calibrated\endcsname{300}
\expandafter\def\csname cv@g2.FT|aware|2s|P2|TPR_default\endcsname{0.257}
\expandafter\def\csname cvlo@g2.FT|aware|2s|P2|TPR_default\endcsname{20.0}
\expandafter\def\csname cvhi@g2.FT|aware|2s|P2|TPR_default\endcsname{31.6}
\expandafter\def\csname cvn@g2.FT|aware|2s|P2|TPR_default\endcsname{77}
\expandafter\def\csname cvd@g2.FT|aware|2s|P2|TPR_default\endcsname{300}
\expandafter\def\csname cv@g2.FT|aware|2s|P2|payload20|FPR_ub95\endcsname{0.000539}
\expandafter\def\csname cvn@g2.FT|aware|2s|P2|payload20|FPR_ub95\endcsname{0}
\expandafter\def\csname cvd@g2.FT|aware|2s|P2|payload20|FPR_ub95\endcsname{5{,}559}
\expandafter\def\csname cv@g2.FT|aware|2s|P2|payload20|TPR_calibrated\endcsname{0.213}
\expandafter\def\csname cvlo@g2.FT|aware|2s|P2|payload20|TPR_calibrated\endcsname{16.6}
\expandafter\def\csname cvhi@g2.FT|aware|2s|P2|payload20|TPR_calibrated\endcsname{26.7}
\expandafter\def\csname cvn@g2.FT|aware|2s|P2|payload20|TPR_calibrated\endcsname{64}
\expandafter\def\csname cvd@g2.FT|aware|2s|P2|payload20|TPR_calibrated\endcsname{300}
\expandafter\def\csname cv@g2.FT|aware|2s|P2|presence|FPR_ub95\endcsname{0.0026}
\expandafter\def\csname cvn@g2.FT|aware|2s|P2|presence|FPR_ub95\endcsname{8}
\expandafter\def\csname cvd@g2.FT|aware|2s|P2|presence|FPR_ub95\endcsname{5{,}559}
\expandafter\def\csname cv@g2.FT|aware|2s|P2|presence|TPR_calibrated\endcsname{0.0967}
\expandafter\def\csname cvlo@g2.FT|aware|2s|P2|presence|TPR_calibrated\endcsname{6.0}
\expandafter\def\csname cvhi@g2.FT|aware|2s|P2|presence|TPR_calibrated\endcsname{13.7}
\expandafter\def\csname cvn@g2.FT|aware|2s|P2|presence|TPR_calibrated\endcsname{29}
\expandafter\def\csname cvd@g2.FT|aware|2s|P2|presence|TPR_calibrated\endcsname{300}
\expandafter\def\csname cv@g2.FT|aware|2s|P3|TPR_default\endcsname{0.27}
\expandafter\def\csname cvlo@g2.FT|aware|2s|P3|TPR_default\endcsname{21.1}
\expandafter\def\csname cvhi@g2.FT|aware|2s|P3|TPR_default\endcsname{33.2}
\expandafter\def\csname cvn@g2.FT|aware|2s|P3|TPR_default\endcsname{81}
\expandafter\def\csname cvd@g2.FT|aware|2s|P3|TPR_default\endcsname{300}
\expandafter\def\csname cv@g2.FT|aware|2s|P3|payload20|FPR_ub95\endcsname{0.000539}
\expandafter\def\csname cvn@g2.FT|aware|2s|P3|payload20|FPR_ub95\endcsname{0}
\expandafter\def\csname cvd@g2.FT|aware|2s|P3|payload20|FPR_ub95\endcsname{5{,}559}
\expandafter\def\csname cv@g2.FT|aware|2s|P3|payload20|TPR_calibrated\endcsname{0.19}
\expandafter\def\csname cvlo@g2.FT|aware|2s|P3|payload20|TPR_calibrated\endcsname{14.6}
\expandafter\def\csname cvhi@g2.FT|aware|2s|P3|payload20|TPR_calibrated\endcsname{23.8}
\expandafter\def\csname cvn@g2.FT|aware|2s|P3|payload20|TPR_calibrated\endcsname{57}
\expandafter\def\csname cvd@g2.FT|aware|2s|P3|payload20|TPR_calibrated\endcsname{300}
\expandafter\def\csname cv@g2.FT|aware|2s|P3|presence|FPR_ub95\endcsname{0.00165}
\expandafter\def\csname cvn@g2.FT|aware|2s|P3|presence|FPR_ub95\endcsname{4}
\expandafter\def\csname cvd@g2.FT|aware|2s|P3|presence|FPR_ub95\endcsname{5{,}559}
\expandafter\def\csname cv@g2.FT|aware|2s|P3|presence|TPR_calibrated\endcsname{0.1}
\expandafter\def\csname cvlo@g2.FT|aware|2s|P3|presence|TPR_calibrated\endcsname{6.6}
\expandafter\def\csname cvhi@g2.FT|aware|2s|P3|presence|TPR_calibrated\endcsname{13.8}
\expandafter\def\csname cvn@g2.FT|aware|2s|P3|presence|TPR_calibrated\endcsname{30}
\expandafter\def\csname cvd@g2.FT|aware|2s|P3|presence|TPR_calibrated\endcsname{300}
\expandafter\def\csname cv@g2.FT|aware|2s|P4a|TPR_default\endcsname{0.0667}
\expandafter\def\csname cvlo@g2.FT|aware|2s|P4a|TPR_default\endcsname{4.0}
\expandafter\def\csname cvhi@g2.FT|aware|2s|P4a|TPR_default\endcsname{9.4}
\expandafter\def\csname cvn@g2.FT|aware|2s|P4a|TPR_default\endcsname{20}
\expandafter\def\csname cvd@g2.FT|aware|2s|P4a|TPR_default\endcsname{300}
\expandafter\def\csname cv@g2.FT|aware|2s|P4a|payload20|FPR_ub95\endcsname{0.000853}
\expandafter\def\csname cvn@g2.FT|aware|2s|P4a|payload20|FPR_ub95\endcsname{1}
\expandafter\def\csname cvd@g2.FT|aware|2s|P4a|payload20|FPR_ub95\endcsname{5{,}559}
\expandafter\def\csname cv@g2.FT|aware|2s|P4a|payload20|TPR_calibrated\endcsname{0.03}
\expandafter\def\csname cvlo@g2.FT|aware|2s|P4a|payload20|TPR_calibrated\endcsname{1.0}
\expandafter\def\csname cvhi@g2.FT|aware|2s|P4a|payload20|TPR_calibrated\endcsname{5.3}
\expandafter\def\csname cvn@g2.FT|aware|2s|P4a|payload20|TPR_calibrated\endcsname{9}
\expandafter\def\csname cvd@g2.FT|aware|2s|P4a|payload20|TPR_calibrated\endcsname{300}
\expandafter\def\csname cv@g2.FT|aware|2s|P4a|presence|FPR_ub95\endcsname{0.0026}
\expandafter\def\csname cvn@g2.FT|aware|2s|P4a|presence|FPR_ub95\endcsname{8}
\expandafter\def\csname cvd@g2.FT|aware|2s|P4a|presence|FPR_ub95\endcsname{5{,}559}
\expandafter\def\csname cv@g2.FT|aware|2s|P4a|presence|TPR_calibrated\endcsname{0.0233}
\expandafter\def\csname cvlo@g2.FT|aware|2s|P4a|presence|TPR_calibrated\endcsname{0.7}
\expandafter\def\csname cvhi@g2.FT|aware|2s|P4a|presence|TPR_calibrated\endcsname{4.0}
\expandafter\def\csname cvn@g2.FT|aware|2s|P4a|presence|TPR_calibrated\endcsname{7}
\expandafter\def\csname cvd@g2.FT|aware|2s|P4a|presence|TPR_calibrated\endcsname{300}
\expandafter\def\csname cv@g2.FT|aware|5s|C0|TPR_default\endcsname{0.997}
\expandafter\def\csname cvlo@g2.FT|aware|5s|C0|TPR_default\endcsname{99.0}
\expandafter\def\csname cvhi@g2.FT|aware|5s|C0|TPR_default\endcsname{100.0}
\expandafter\def\csname cvn@g2.FT|aware|5s|C0|TPR_default\endcsname{299}
\expandafter\def\csname cvd@g2.FT|aware|5s|C0|TPR_default\endcsname{300}
\expandafter\def\csname cv@g2.FT|aware|5s|C0|payload20|FPR_ub95\endcsname{0.000853}
\expandafter\def\csname cvn@g2.FT|aware|5s|C0|payload20|FPR_ub95\endcsname{1}
\expandafter\def\csname cvd@g2.FT|aware|5s|C0|payload20|FPR_ub95\endcsname{5{,}559}
\expandafter\def\csname cv@g2.FT|aware|5s|C0|payload20|TPR_calibrated\endcsname{0.993}
\expandafter\def\csname cvlo@g2.FT|aware|5s|C0|payload20|TPR_calibrated\endcsname{98.3}
\expandafter\def\csname cvhi@g2.FT|aware|5s|C0|payload20|TPR_calibrated\endcsname{100.0}
\expandafter\def\csname cvn@g2.FT|aware|5s|C0|payload20|TPR_calibrated\endcsname{298}
\expandafter\def\csname cvd@g2.FT|aware|5s|C0|payload20|TPR_calibrated\endcsname{300}
\expandafter\def\csname cv@g2.FT|aware|5s|C0|presence|FPR_ub95\endcsname{0.00305}
\expandafter\def\csname cvn@g2.FT|aware|5s|C0|presence|FPR_ub95\endcsname{10}
\expandafter\def\csname cvd@g2.FT|aware|5s|C0|presence|FPR_ub95\endcsname{5{,}559}
\expandafter\def\csname cv@g2.FT|aware|5s|C0|presence|TPR_calibrated\endcsname{0.997}
\expandafter\def\csname cvlo@g2.FT|aware|5s|C0|presence|TPR_calibrated\endcsname{99.0}
\expandafter\def\csname cvhi@g2.FT|aware|5s|C0|presence|TPR_calibrated\endcsname{100.0}
\expandafter\def\csname cvn@g2.FT|aware|5s|C0|presence|TPR_calibrated\endcsname{299}
\expandafter\def\csname cvd@g2.FT|aware|5s|C0|presence|TPR_calibrated\endcsname{300}
\expandafter\def\csname cv@g2.FT|aware|5s|P1|TPR_default\endcsname{0.62}
\expandafter\def\csname cvlo@g2.FT|aware|5s|P1|TPR_default\endcsname{55.4}
\expandafter\def\csname cvhi@g2.FT|aware|5s|P1|TPR_default\endcsname{68.5}
\expandafter\def\csname cvn@g2.FT|aware|5s|P1|TPR_default\endcsname{186}
\expandafter\def\csname cvd@g2.FT|aware|5s|P1|TPR_default\endcsname{300}
\expandafter\def\csname cv@g2.FT|aware|5s|P1|payload20|FPR_ub95\endcsname{0.00113}
\expandafter\def\csname cvn@g2.FT|aware|5s|P1|payload20|FPR_ub95\endcsname{2}
\expandafter\def\csname cvd@g2.FT|aware|5s|P1|payload20|FPR_ub95\endcsname{5{,}559}
\expandafter\def\csname cv@g2.FT|aware|5s|P1|payload20|TPR_calibrated\endcsname{0.65}
\expandafter\def\csname cvlo@g2.FT|aware|5s|P1|payload20|TPR_calibrated\endcsname{59.7}
\expandafter\def\csname cvhi@g2.FT|aware|5s|P1|payload20|TPR_calibrated\endcsname{70.5}
\expandafter\def\csname cvn@g2.FT|aware|5s|P1|payload20|TPR_calibrated\endcsname{195}
\expandafter\def\csname cvd@g2.FT|aware|5s|P1|payload20|TPR_calibrated\endcsname{300}
\expandafter\def\csname cv@g2.FT|aware|5s|P1|presence|FPR_ub95\endcsname{0.00282}
\expandafter\def\csname cvn@g2.FT|aware|5s|P1|presence|FPR_ub95\endcsname{9}
\expandafter\def\csname cvd@g2.FT|aware|5s|P1|presence|FPR_ub95\endcsname{5{,}559}
\expandafter\def\csname cv@g2.FT|aware|5s|P1|presence|TPR_calibrated\endcsname{0.517}
\expandafter\def\csname cvlo@g2.FT|aware|5s|P1|presence|TPR_calibrated\endcsname{45.7}
\expandafter\def\csname cvhi@g2.FT|aware|5s|P1|presence|TPR_calibrated\endcsname{57.8}
\expandafter\def\csname cvn@g2.FT|aware|5s|P1|presence|TPR_calibrated\endcsname{155}
\expandafter\def\csname cvd@g2.FT|aware|5s|P1|presence|TPR_calibrated\endcsname{300}
\expandafter\def\csname cv@g2.FT|aware|5s|P2|TPR_default\endcsname{0.607}
\expandafter\def\csname cvlo@g2.FT|aware|5s|P2|TPR_default\endcsname{54.0}
\expandafter\def\csname cvhi@g2.FT|aware|5s|P2|TPR_default\endcsname{67.3}
\expandafter\def\csname cvn@g2.FT|aware|5s|P2|TPR_default\endcsname{182}
\expandafter\def\csname cvd@g2.FT|aware|5s|P2|TPR_default\endcsname{300}
\expandafter\def\csname cv@g2.FT|aware|5s|P2|payload20|FPR_ub95\endcsname{0.00139}
\expandafter\def\csname cvn@g2.FT|aware|5s|P2|payload20|FPR_ub95\endcsname{3}
\expandafter\def\csname cvd@g2.FT|aware|5s|P2|payload20|FPR_ub95\endcsname{5{,}559}
\expandafter\def\csname cv@g2.FT|aware|5s|P2|payload20|TPR_calibrated\endcsname{0.57}
\expandafter\def\csname cvlo@g2.FT|aware|5s|P2|payload20|TPR_calibrated\endcsname{51.5}
\expandafter\def\csname cvhi@g2.FT|aware|5s|P2|payload20|TPR_calibrated\endcsname{62.4}
\expandafter\def\csname cvn@g2.FT|aware|5s|P2|payload20|TPR_calibrated\endcsname{171}
\expandafter\def\csname cvd@g2.FT|aware|5s|P2|payload20|TPR_calibrated\endcsname{300}
\expandafter\def\csname cv@g2.FT|aware|5s|P2|presence|FPR_ub95\endcsname{0.0026}
\expandafter\def\csname cvn@g2.FT|aware|5s|P2|presence|FPR_ub95\endcsname{8}
\expandafter\def\csname cvd@g2.FT|aware|5s|P2|presence|FPR_ub95\endcsname{5{,}559}
\expandafter\def\csname cv@g2.FT|aware|5s|P2|presence|TPR_calibrated\endcsname{0.503}
\expandafter\def\csname cvlo@g2.FT|aware|5s|P2|presence|TPR_calibrated\endcsname{43.0}
\expandafter\def\csname cvhi@g2.FT|aware|5s|P2|presence|TPR_calibrated\endcsname{57.3}
\expandafter\def\csname cvn@g2.FT|aware|5s|P2|presence|TPR_calibrated\endcsname{151}
\expandafter\def\csname cvd@g2.FT|aware|5s|P2|presence|TPR_calibrated\endcsname{300}
\expandafter\def\csname cv@g2.FT|aware|5s|P3|TPR_default\endcsname{0.58}
\expandafter\def\csname cvlo@g2.FT|aware|5s|P3|TPR_default\endcsname{51.3}
\expandafter\def\csname cvhi@g2.FT|aware|5s|P3|TPR_default\endcsname{64.3}
\expandafter\def\csname cvn@g2.FT|aware|5s|P3|TPR_default\endcsname{174}
\expandafter\def\csname cvd@g2.FT|aware|5s|P3|TPR_default\endcsname{300}
\expandafter\def\csname cv@g2.FT|aware|5s|P3|payload20|FPR_ub95\endcsname{0.000539}
\expandafter\def\csname cvn@g2.FT|aware|5s|P3|payload20|FPR_ub95\endcsname{0}
\expandafter\def\csname cvd@g2.FT|aware|5s|P3|payload20|FPR_ub95\endcsname{5{,}559}
\expandafter\def\csname cv@g2.FT|aware|5s|P3|payload20|TPR_calibrated\endcsname{0.627}
\expandafter\def\csname cvlo@g2.FT|aware|5s|P3|payload20|TPR_calibrated\endcsname{56.8}
\expandafter\def\csname cvhi@g2.FT|aware|5s|P3|payload20|TPR_calibrated\endcsname{68.2}
\expandafter\def\csname cvn@g2.FT|aware|5s|P3|payload20|TPR_calibrated\endcsname{188}
\expandafter\def\csname cvd@g2.FT|aware|5s|P3|payload20|TPR_calibrated\endcsname{300}
\expandafter\def\csname cv@g2.FT|aware|5s|P3|presence|FPR_ub95\endcsname{0.00165}
\expandafter\def\csname cvn@g2.FT|aware|5s|P3|presence|FPR_ub95\endcsname{4}
\expandafter\def\csname cvd@g2.FT|aware|5s|P3|presence|FPR_ub95\endcsname{5{,}559}
\expandafter\def\csname cv@g2.FT|aware|5s|P3|presence|TPR_calibrated\endcsname{0.453}
\expandafter\def\csname cvlo@g2.FT|aware|5s|P3|presence|TPR_calibrated\endcsname{38.5}
\expandafter\def\csname cvhi@g2.FT|aware|5s|P3|presence|TPR_calibrated\endcsname{52.0}
\expandafter\def\csname cvn@g2.FT|aware|5s|P3|presence|TPR_calibrated\endcsname{136}
\expandafter\def\csname cvd@g2.FT|aware|5s|P3|presence|TPR_calibrated\endcsname{300}
\expandafter\def\csname cv@g2.FT|aware|5s|P4a|TPR_default\endcsname{0.11}
\expandafter\def\csname cvlo@g2.FT|aware|5s|P4a|TPR_default\endcsname{7.0}
\expandafter\def\csname cvhi@g2.FT|aware|5s|P4a|TPR_default\endcsname{15.2}
\expandafter\def\csname cvn@g2.FT|aware|5s|P4a|TPR_default\endcsname{33}
\expandafter\def\csname cvd@g2.FT|aware|5s|P4a|TPR_default\endcsname{300}
\expandafter\def\csname cv@g2.FT|aware|5s|P4a|payload20|FPR_ub95\endcsname{0.00165}
\expandafter\def\csname cvn@g2.FT|aware|5s|P4a|payload20|FPR_ub95\endcsname{4}
\expandafter\def\csname cvd@g2.FT|aware|5s|P4a|payload20|FPR_ub95\endcsname{5{,}559}
\expandafter\def\csname cv@g2.FT|aware|5s|P4a|payload20|TPR_calibrated\endcsname{0.373}
\expandafter\def\csname cvlo@g2.FT|aware|5s|P4a|payload20|TPR_calibrated\endcsname{31.5}
\expandafter\def\csname cvhi@g2.FT|aware|5s|P4a|payload20|TPR_calibrated\endcsname{42.7}
\expandafter\def\csname cvn@g2.FT|aware|5s|P4a|payload20|TPR_calibrated\endcsname{112}
\expandafter\def\csname cvd@g2.FT|aware|5s|P4a|payload20|TPR_calibrated\endcsname{300}
\expandafter\def\csname cv@g2.FT|aware|5s|P4a|presence|FPR_ub95\endcsname{0.00139}
\expandafter\def\csname cvn@g2.FT|aware|5s|P4a|presence|FPR_ub95\endcsname{3}
\expandafter\def\csname cvd@g2.FT|aware|5s|P4a|presence|FPR_ub95\endcsname{5{,}559}
\expandafter\def\csname cv@g2.FT|aware|5s|P4a|presence|TPR_calibrated\endcsname{0.0533}
\expandafter\def\csname cvlo@g2.FT|aware|5s|P4a|presence|TPR_calibrated\endcsname{3.0}
\expandafter\def\csname cvhi@g2.FT|aware|5s|P4a|presence|TPR_calibrated\endcsname{8.1}
\expandafter\def\csname cvn@g2.FT|aware|5s|P4a|presence|TPR_calibrated\endcsname{16}
\expandafter\def\csname cvd@g2.FT|aware|5s|P4a|presence|TPR_calibrated\endcsname{300}
\expandafter\def\csname cv@g2.FT|craw|2s|C0|TPR_default\endcsname{1}
\expandafter\def\csname cvlo@g2.FT|craw|2s|C0|TPR_default\endcsname{100.0}
\expandafter\def\csname cvhi@g2.FT|craw|2s|C0|TPR_default\endcsname{100.0}
\expandafter\def\csname cvn@g2.FT|craw|2s|C0|TPR_default\endcsname{300}
\expandafter\def\csname cvd@g2.FT|craw|2s|C0|TPR_default\endcsname{300}
\expandafter\def\csname cv@g2.FT|craw|2s|C0|payload10|FPR_ub95\endcsname{0.00213}
\expandafter\def\csname cvn@g2.FT|craw|2s|C0|payload10|FPR_ub95\endcsname{6}
\expandafter\def\csname cvd@g2.FT|craw|2s|C0|payload10|FPR_ub95\endcsname{5{,}559}
\expandafter\def\csname cv@g2.FT|craw|2s|C0|payload10|TPR_calibrated\endcsname{1}
\expandafter\def\csname cvlo@g2.FT|craw|2s|C0|payload10|TPR_calibrated\endcsname{100.0}
\expandafter\def\csname cvhi@g2.FT|craw|2s|C0|payload10|TPR_calibrated\endcsname{100.0}
\expandafter\def\csname cvn@g2.FT|craw|2s|C0|payload10|TPR_calibrated\endcsname{300}
\expandafter\def\csname cvd@g2.FT|craw|2s|C0|payload10|TPR_calibrated\endcsname{300}
\expandafter\def\csname cv@g2.FT|craw|2s|P1|TPR_default\endcsname{0.997}
\expandafter\def\csname cvlo@g2.FT|craw|2s|P1|TPR_default\endcsname{99.0}
\expandafter\def\csname cvhi@g2.FT|craw|2s|P1|TPR_default\endcsname{100.0}
\expandafter\def\csname cvn@g2.FT|craw|2s|P1|TPR_default\endcsname{299}
\expandafter\def\csname cvd@g2.FT|craw|2s|P1|TPR_default\endcsname{300}
\expandafter\def\csname cv@g2.FT|craw|2s|P1|payload10|FPR_ub95\endcsname{0.000539}
\expandafter\def\csname cvn@g2.FT|craw|2s|P1|payload10|FPR_ub95\endcsname{0}
\expandafter\def\csname cvd@g2.FT|craw|2s|P1|payload10|FPR_ub95\endcsname{5{,}559}
\expandafter\def\csname cv@g2.FT|craw|2s|P1|payload10|TPR_calibrated\endcsname{0}
\expandafter\def\csname cvlo@g2.FT|craw|2s|P1|payload10|TPR_calibrated\endcsname{0.0}
\expandafter\def\csname cvhi@g2.FT|craw|2s|P1|payload10|TPR_calibrated\endcsname{0.0}
\expandafter\def\csname cvn@g2.FT|craw|2s|P1|payload10|TPR_calibrated\endcsname{0}
\expandafter\def\csname cvd@g2.FT|craw|2s|P1|payload10|TPR_calibrated\endcsname{300}
\expandafter\def\csname cv@g2.FT|craw|2s|P2|TPR_default\endcsname{1}
\expandafter\def\csname cvlo@g2.FT|craw|2s|P2|TPR_default\endcsname{100.0}
\expandafter\def\csname cvhi@g2.FT|craw|2s|P2|TPR_default\endcsname{100.0}
\expandafter\def\csname cvn@g2.FT|craw|2s|P2|TPR_default\endcsname{300}
\expandafter\def\csname cvd@g2.FT|craw|2s|P2|TPR_default\endcsname{300}
\expandafter\def\csname cv@g2.FT|craw|2s|P2|payload10|FPR_ub95\endcsname{0.000539}
\expandafter\def\csname cvn@g2.FT|craw|2s|P2|payload10|FPR_ub95\endcsname{0}
\expandafter\def\csname cvd@g2.FT|craw|2s|P2|payload10|FPR_ub95\endcsname{5{,}559}
\expandafter\def\csname cv@g2.FT|craw|2s|P2|payload10|TPR_calibrated\endcsname{0}
\expandafter\def\csname cvlo@g2.FT|craw|2s|P2|payload10|TPR_calibrated\endcsname{0.0}
\expandafter\def\csname cvhi@g2.FT|craw|2s|P2|payload10|TPR_calibrated\endcsname{0.0}
\expandafter\def\csname cvn@g2.FT|craw|2s|P2|payload10|TPR_calibrated\endcsname{0}
\expandafter\def\csname cvd@g2.FT|craw|2s|P2|payload10|TPR_calibrated\endcsname{300}
\expandafter\def\csname cv@g2.FT|craw|2s|P3|TPR_default\endcsname{0.987}
\expandafter\def\csname cvlo@g2.FT|craw|2s|P3|TPR_default\endcsname{97.3}
\expandafter\def\csname cvhi@g2.FT|craw|2s|P3|TPR_default\endcsname{99.7}
\expandafter\def\csname cvn@g2.FT|craw|2s|P3|TPR_default\endcsname{296}
\expandafter\def\csname cvd@g2.FT|craw|2s|P3|TPR_default\endcsname{300}
\expandafter\def\csname cv@g2.FT|craw|2s|P3|payload10|FPR_ub95\endcsname{0.00139}
\expandafter\def\csname cvn@g2.FT|craw|2s|P3|payload10|FPR_ub95\endcsname{3}
\expandafter\def\csname cvd@g2.FT|craw|2s|P3|payload10|FPR_ub95\endcsname{5{,}559}
\expandafter\def\csname cv@g2.FT|craw|2s|P3|payload10|TPR_calibrated\endcsname{0.987}
\expandafter\def\csname cvlo@g2.FT|craw|2s|P3|payload10|TPR_calibrated\endcsname{97.3}
\expandafter\def\csname cvhi@g2.FT|craw|2s|P3|payload10|TPR_calibrated\endcsname{99.7}
\expandafter\def\csname cvn@g2.FT|craw|2s|P3|payload10|TPR_calibrated\endcsname{296}
\expandafter\def\csname cvd@g2.FT|craw|2s|P3|payload10|TPR_calibrated\endcsname{300}
\expandafter\def\csname cv@g2.FT|craw|2s|P4a|TPR_default\endcsname{0.913}
\expandafter\def\csname cvlo@g2.FT|craw|2s|P4a|TPR_default\endcsname{87.9}
\expandafter\def\csname cvhi@g2.FT|craw|2s|P4a|TPR_default\endcsname{94.3}
\expandafter\def\csname cvn@g2.FT|craw|2s|P4a|TPR_default\endcsname{274}
\expandafter\def\csname cvd@g2.FT|craw|2s|P4a|TPR_default\endcsname{300}
\expandafter\def\csname cv@g2.FT|craw|2s|P4a|payload10|FPR_ub95\endcsname{0.00189}
\expandafter\def\csname cvn@g2.FT|craw|2s|P4a|payload10|FPR_ub95\endcsname{5}
\expandafter\def\csname cvd@g2.FT|craw|2s|P4a|payload10|FPR_ub95\endcsname{5{,}559}
\expandafter\def\csname cv@g2.FT|craw|2s|P4a|payload10|TPR_calibrated\endcsname{0.913}
\expandafter\def\csname cvlo@g2.FT|craw|2s|P4a|payload10|TPR_calibrated\endcsname{87.9}
\expandafter\def\csname cvhi@g2.FT|craw|2s|P4a|payload10|TPR_calibrated\endcsname{94.3}
\expandafter\def\csname cvn@g2.FT|craw|2s|P4a|payload10|TPR_calibrated\endcsname{274}
\expandafter\def\csname cvd@g2.FT|craw|2s|P4a|payload10|TPR_calibrated\endcsname{300}
\expandafter\def\csname cv@g2.FT|craw|5s|C0|TPR_default\endcsname{1}
\expandafter\def\csname cvlo@g2.FT|craw|5s|C0|TPR_default\endcsname{100.0}
\expandafter\def\csname cvhi@g2.FT|craw|5s|C0|TPR_default\endcsname{100.0}
\expandafter\def\csname cvn@g2.FT|craw|5s|C0|TPR_default\endcsname{300}
\expandafter\def\csname cvd@g2.FT|craw|5s|C0|TPR_default\endcsname{300}
\expandafter\def\csname cv@g2.FT|craw|5s|C0|payload10|FPR_ub95\endcsname{0.00189}
\expandafter\def\csname cvn@g2.FT|craw|5s|C0|payload10|FPR_ub95\endcsname{5}
\expandafter\def\csname cvd@g2.FT|craw|5s|C0|payload10|FPR_ub95\endcsname{5{,}559}
\expandafter\def\csname cv@g2.FT|craw|5s|C0|payload10|TPR_calibrated\endcsname{1}
\expandafter\def\csname cvlo@g2.FT|craw|5s|C0|payload10|TPR_calibrated\endcsname{100.0}
\expandafter\def\csname cvhi@g2.FT|craw|5s|C0|payload10|TPR_calibrated\endcsname{100.0}
\expandafter\def\csname cvn@g2.FT|craw|5s|C0|payload10|TPR_calibrated\endcsname{300}
\expandafter\def\csname cvd@g2.FT|craw|5s|C0|payload10|TPR_calibrated\endcsname{300}
\expandafter\def\csname cv@g2.FT|craw|5s|P1|TPR_default\endcsname{1}
\expandafter\def\csname cvlo@g2.FT|craw|5s|P1|TPR_default\endcsname{100.0}
\expandafter\def\csname cvhi@g2.FT|craw|5s|P1|TPR_default\endcsname{100.0}
\expandafter\def\csname cvn@g2.FT|craw|5s|P1|TPR_default\endcsname{300}
\expandafter\def\csname cvd@g2.FT|craw|5s|P1|TPR_default\endcsname{300}
\expandafter\def\csname cv@g2.FT|craw|5s|P1|payload10|FPR_ub95\endcsname{0.00189}
\expandafter\def\csname cvn@g2.FT|craw|5s|P1|payload10|FPR_ub95\endcsname{5}
\expandafter\def\csname cvd@g2.FT|craw|5s|P1|payload10|FPR_ub95\endcsname{5{,}559}
\expandafter\def\csname cv@g2.FT|craw|5s|P1|payload10|TPR_calibrated\endcsname{1}
\expandafter\def\csname cvlo@g2.FT|craw|5s|P1|payload10|TPR_calibrated\endcsname{100.0}
\expandafter\def\csname cvhi@g2.FT|craw|5s|P1|payload10|TPR_calibrated\endcsname{100.0}
\expandafter\def\csname cvn@g2.FT|craw|5s|P1|payload10|TPR_calibrated\endcsname{300}
\expandafter\def\csname cvd@g2.FT|craw|5s|P1|payload10|TPR_calibrated\endcsname{300}
\expandafter\def\csname cv@g2.FT|craw|5s|P2|TPR_default\endcsname{1}
\expandafter\def\csname cvlo@g2.FT|craw|5s|P2|TPR_default\endcsname{100.0}
\expandafter\def\csname cvhi@g2.FT|craw|5s|P2|TPR_default\endcsname{100.0}
\expandafter\def\csname cvn@g2.FT|craw|5s|P2|TPR_default\endcsname{300}
\expandafter\def\csname cvd@g2.FT|craw|5s|P2|TPR_default\endcsname{300}
\expandafter\def\csname cv@g2.FT|craw|5s|P2|payload10|FPR_ub95\endcsname{0.000539}
\expandafter\def\csname cvn@g2.FT|craw|5s|P2|payload10|FPR_ub95\endcsname{0}
\expandafter\def\csname cvd@g2.FT|craw|5s|P2|payload10|FPR_ub95\endcsname{5{,}559}
\expandafter\def\csname cv@g2.FT|craw|5s|P2|payload10|TPR_calibrated\endcsname{0}
\expandafter\def\csname cvlo@g2.FT|craw|5s|P2|payload10|TPR_calibrated\endcsname{0.0}
\expandafter\def\csname cvhi@g2.FT|craw|5s|P2|payload10|TPR_calibrated\endcsname{0.0}
\expandafter\def\csname cvn@g2.FT|craw|5s|P2|payload10|TPR_calibrated\endcsname{0}
\expandafter\def\csname cvd@g2.FT|craw|5s|P2|payload10|TPR_calibrated\endcsname{300}
\expandafter\def\csname cv@g2.FT|craw|5s|P3|TPR_default\endcsname{0.993}
\expandafter\def\csname cvlo@g2.FT|craw|5s|P3|TPR_default\endcsname{98.3}
\expandafter\def\csname cvhi@g2.FT|craw|5s|P3|TPR_default\endcsname{100.0}
\expandafter\def\csname cvn@g2.FT|craw|5s|P3|TPR_default\endcsname{298}
\expandafter\def\csname cvd@g2.FT|craw|5s|P3|TPR_default\endcsname{300}
\expandafter\def\csname cv@g2.FT|craw|5s|P3|payload10|FPR_ub95\endcsname{0.00236}
\expandafter\def\csname cvn@g2.FT|craw|5s|P3|payload10|FPR_ub95\endcsname{7}
\expandafter\def\csname cvd@g2.FT|craw|5s|P3|payload10|FPR_ub95\endcsname{5{,}559}
\expandafter\def\csname cv@g2.FT|craw|5s|P3|payload10|TPR_calibrated\endcsname{0.993}
\expandafter\def\csname cvlo@g2.FT|craw|5s|P3|payload10|TPR_calibrated\endcsname{98.3}
\expandafter\def\csname cvhi@g2.FT|craw|5s|P3|payload10|TPR_calibrated\endcsname{100.0}
\expandafter\def\csname cvn@g2.FT|craw|5s|P3|payload10|TPR_calibrated\endcsname{298}
\expandafter\def\csname cvd@g2.FT|craw|5s|P3|payload10|TPR_calibrated\endcsname{300}
\expandafter\def\csname cv@g2.FT|craw|5s|P4a|TPR_default\endcsname{0.973}
\expandafter\def\csname cvlo@g2.FT|craw|5s|P4a|TPR_default\endcsname{95.6}
\expandafter\def\csname cvhi@g2.FT|craw|5s|P4a|TPR_default\endcsname{99.0}
\expandafter\def\csname cvn@g2.FT|craw|5s|P4a|TPR_default\endcsname{292}
\expandafter\def\csname cvd@g2.FT|craw|5s|P4a|TPR_default\endcsname{300}
\expandafter\def\csname cv@g2.FT|craw|5s|P4a|payload10|FPR_ub95\endcsname{0.00327}
\expandafter\def\csname cvn@g2.FT|craw|5s|P4a|payload10|FPR_ub95\endcsname{11}
\expandafter\def\csname cvd@g2.FT|craw|5s|P4a|payload10|FPR_ub95\endcsname{5{,}559}
\expandafter\def\csname cv@g2.FT|craw|5s|P4a|payload10|TPR_calibrated\endcsname{0.973}
\expandafter\def\csname cvlo@g2.FT|craw|5s|P4a|payload10|TPR_calibrated\endcsname{95.6}
\expandafter\def\csname cvhi@g2.FT|craw|5s|P4a|payload10|TPR_calibrated\endcsname{99.0}
\expandafter\def\csname cvn@g2.FT|craw|5s|P4a|payload10|TPR_calibrated\endcsname{292}
\expandafter\def\csname cvd@g2.FT|craw|5s|P4a|payload10|TPR_calibrated\endcsname{300}
\expandafter\def\csname cv@g2.FT|perth|2s|C0|TPR_default\endcsname{0.997}
\expandafter\def\csname cvlo@g2.FT|perth|2s|C0|TPR_default\endcsname{99.0}
\expandafter\def\csname cvhi@g2.FT|perth|2s|C0|TPR_default\endcsname{100.0}
\expandafter\def\csname cvn@g2.FT|perth|2s|C0|TPR_default\endcsname{299}
\expandafter\def\csname cvd@g2.FT|perth|2s|C0|TPR_default\endcsname{300}
\expandafter\def\csname cv@g2.FT|perth|2s|C0|presence|FPR_ub95\endcsname{0.00282}
\expandafter\def\csname cvn@g2.FT|perth|2s|C0|presence|FPR_ub95\endcsname{9}
\expandafter\def\csname cvd@g2.FT|perth|2s|C0|presence|FPR_ub95\endcsname{5{,}559}
\expandafter\def\csname cv@g2.FT|perth|2s|C0|presence|TPR_calibrated\endcsname{0.94}
\expandafter\def\csname cvlo@g2.FT|perth|2s|C0|presence|TPR_calibrated\endcsname{90.7}
\expandafter\def\csname cvhi@g2.FT|perth|2s|C0|presence|TPR_calibrated\endcsname{96.7}
\expandafter\def\csname cvn@g2.FT|perth|2s|C0|presence|TPR_calibrated\endcsname{282}
\expandafter\def\csname cvd@g2.FT|perth|2s|C0|presence|TPR_calibrated\endcsname{300}
\expandafter\def\csname cv@g2.FT|perth|2s|P1|TPR_default\endcsname{0.93}
\expandafter\def\csname cvlo@g2.FT|perth|2s|P1|TPR_default\endcsname{89.6}
\expandafter\def\csname cvhi@g2.FT|perth|2s|P1|TPR_default\endcsname{96.0}
\expandafter\def\csname cvn@g2.FT|perth|2s|P1|TPR_default\endcsname{279}
\expandafter\def\csname cvd@g2.FT|perth|2s|P1|TPR_default\endcsname{300}
\expandafter\def\csname cv@g2.FT|perth|2s|P1|presence|FPR_ub95\endcsname{0.000853}
\expandafter\def\csname cvn@g2.FT|perth|2s|P1|presence|FPR_ub95\endcsname{1}
\expandafter\def\csname cvd@g2.FT|perth|2s|P1|presence|FPR_ub95\endcsname{5{,}559}
\expandafter\def\csname cv@g2.FT|perth|2s|P1|presence|TPR_calibrated\endcsname{0.707}
\expandafter\def\csname cvlo@g2.FT|perth|2s|P1|presence|TPR_calibrated\endcsname{63.3}
\expandafter\def\csname cvhi@g2.FT|perth|2s|P1|presence|TPR_calibrated\endcsname{77.8}
\expandafter\def\csname cvn@g2.FT|perth|2s|P1|presence|TPR_calibrated\endcsname{212}
\expandafter\def\csname cvd@g2.FT|perth|2s|P1|presence|TPR_calibrated\endcsname{300}
\expandafter\def\csname cv@g2.FT|perth|2s|P2|TPR_default\endcsname{0.847}
\expandafter\def\csname cvlo@g2.FT|perth|2s|P2|TPR_default\endcsname{79.8}
\expandafter\def\csname cvhi@g2.FT|perth|2s|P2|TPR_default\endcsname{89.2}
\expandafter\def\csname cvn@g2.FT|perth|2s|P2|TPR_default\endcsname{254}
\expandafter\def\csname cvd@g2.FT|perth|2s|P2|TPR_default\endcsname{300}
\expandafter\def\csname cv@g2.FT|perth|2s|P2|presence|FPR_ub95\endcsname{0.00139}
\expandafter\def\csname cvn@g2.FT|perth|2s|P2|presence|FPR_ub95\endcsname{3}
\expandafter\def\csname cvd@g2.FT|perth|2s|P2|presence|FPR_ub95\endcsname{5{,}559}
\expandafter\def\csname cv@g2.FT|perth|2s|P2|presence|TPR_calibrated\endcsname{0.627}
\expandafter\def\csname cvlo@g2.FT|perth|2s|P2|presence|TPR_calibrated\endcsname{55.3}
\expandafter\def\csname cvhi@g2.FT|perth|2s|P2|presence|TPR_calibrated\endcsname{69.4}
\expandafter\def\csname cvn@g2.FT|perth|2s|P2|presence|TPR_calibrated\endcsname{188}
\expandafter\def\csname cvd@g2.FT|perth|2s|P2|presence|TPR_calibrated\endcsname{300}
\expandafter\def\csname cv@g2.FT|perth|2s|P3|TPR_default\endcsname{0.767}
\expandafter\def\csname cvlo@g2.FT|perth|2s|P3|TPR_default\endcsname{69.2}
\expandafter\def\csname cvhi@g2.FT|perth|2s|P3|TPR_default\endcsname{83.7}
\expandafter\def\csname cvn@g2.FT|perth|2s|P3|TPR_default\endcsname{230}
\expandafter\def\csname cvd@g2.FT|perth|2s|P3|TPR_default\endcsname{300}
\expandafter\def\csname cv@g2.FT|perth|2s|P3|presence|FPR_ub95\endcsname{0.00189}
\expandafter\def\csname cvn@g2.FT|perth|2s|P3|presence|FPR_ub95\endcsname{5}
\expandafter\def\csname cvd@g2.FT|perth|2s|P3|presence|FPR_ub95\endcsname{5{,}559}
\expandafter\def\csname cv@g2.FT|perth|2s|P3|presence|TPR_calibrated\endcsname{0.583}
\expandafter\def\csname cvlo@g2.FT|perth|2s|P3|presence|TPR_calibrated\endcsname{50.3}
\expandafter\def\csname cvhi@g2.FT|perth|2s|P3|presence|TPR_calibrated\endcsname{66.5}
\expandafter\def\csname cvn@g2.FT|perth|2s|P3|presence|TPR_calibrated\endcsname{175}
\expandafter\def\csname cvd@g2.FT|perth|2s|P3|presence|TPR_calibrated\endcsname{300}
\expandafter\def\csname cv@g2.FT|perth|2s|P4a|TPR_default\endcsname{0.38}
\expandafter\def\csname cvlo@g2.FT|perth|2s|P4a|TPR_default\endcsname{29.9}
\expandafter\def\csname cvhi@g2.FT|perth|2s|P4a|TPR_default\endcsname{46.0}
\expandafter\def\csname cvn@g2.FT|perth|2s|P4a|TPR_default\endcsname{114}
\expandafter\def\csname cvd@g2.FT|perth|2s|P4a|TPR_default\endcsname{300}
\expandafter\def\csname cv@g2.FT|perth|2s|P4a|presence|FPR_ub95\endcsname{0.000853}
\expandafter\def\csname cvn@g2.FT|perth|2s|P4a|presence|FPR_ub95\endcsname{1}
\expandafter\def\csname cvd@g2.FT|perth|2s|P4a|presence|FPR_ub95\endcsname{5{,}559}
\expandafter\def\csname cv@g2.FT|perth|2s|P4a|presence|TPR_calibrated\endcsname{0.257}
\expandafter\def\csname cvlo@g2.FT|perth|2s|P4a|presence|TPR_calibrated\endcsname{19.1}
\expandafter\def\csname cvhi@g2.FT|perth|2s|P4a|presence|TPR_calibrated\endcsname{32.1}
\expandafter\def\csname cvn@g2.FT|perth|2s|P4a|presence|TPR_calibrated\endcsname{77}
\expandafter\def\csname cvd@g2.FT|perth|2s|P4a|presence|TPR_calibrated\endcsname{300}
\expandafter\def\csname cv@g2.FT|perth|5s|C0|TPR_default\endcsname{0.997}
\expandafter\def\csname cvlo@g2.FT|perth|5s|C0|TPR_default\endcsname{99.0}
\expandafter\def\csname cvhi@g2.FT|perth|5s|C0|TPR_default\endcsname{100.0}
\expandafter\def\csname cvn@g2.FT|perth|5s|C0|TPR_default\endcsname{299}
\expandafter\def\csname cvd@g2.FT|perth|5s|C0|TPR_default\endcsname{300}
\expandafter\def\csname cv@g2.FT|perth|5s|C0|presence|FPR_ub95\endcsname{0.0069}
\expandafter\def\csname cvn@g2.FT|perth|5s|C0|presence|FPR_ub95\endcsname{28}
\expandafter\def\csname cvd@g2.FT|perth|5s|C0|presence|FPR_ub95\endcsname{5{,}559}
\expandafter\def\csname cv@g2.FT|perth|5s|C0|presence|TPR_calibrated\endcsname{0.99}
\expandafter\def\csname cvlo@g2.FT|perth|5s|C0|presence|TPR_calibrated\endcsname{97.7}
\expandafter\def\csname cvhi@g2.FT|perth|5s|C0|presence|TPR_calibrated\endcsname{100.0}
\expandafter\def\csname cvn@g2.FT|perth|5s|C0|presence|TPR_calibrated\endcsname{297}
\expandafter\def\csname cvd@g2.FT|perth|5s|C0|presence|TPR_calibrated\endcsname{300}
\expandafter\def\csname cv@g2.FT|perth|5s|P1|TPR_default\endcsname{0.963}
\expandafter\def\csname cvlo@g2.FT|perth|5s|P1|TPR_default\endcsname{94.2}
\expandafter\def\csname cvhi@g2.FT|perth|5s|P1|TPR_default\endcsname{98.3}
\expandafter\def\csname cvn@g2.FT|perth|5s|P1|TPR_default\endcsname{289}
\expandafter\def\csname cvd@g2.FT|perth|5s|P1|TPR_default\endcsname{300}
\expandafter\def\csname cv@g2.FT|perth|5s|P1|presence|FPR_ub95\endcsname{0.000853}
\expandafter\def\csname cvn@g2.FT|perth|5s|P1|presence|FPR_ub95\endcsname{1}
\expandafter\def\csname cvd@g2.FT|perth|5s|P1|presence|FPR_ub95\endcsname{5{,}559}
\expandafter\def\csname cv@g2.FT|perth|5s|P1|presence|TPR_calibrated\endcsname{0.823}
\expandafter\def\csname cvlo@g2.FT|perth|5s|P1|presence|TPR_calibrated\endcsname{76.5}
\expandafter\def\csname cvhi@g2.FT|perth|5s|P1|presence|TPR_calibrated\endcsname{87.7}
\expandafter\def\csname cvn@g2.FT|perth|5s|P1|presence|TPR_calibrated\endcsname{247}
\expandafter\def\csname cvd@g2.FT|perth|5s|P1|presence|TPR_calibrated\endcsname{300}
\expandafter\def\csname cv@g2.FT|perth|5s|P2|TPR_default\endcsname{0.917}
\expandafter\def\csname cvlo@g2.FT|perth|5s|P2|TPR_default\endcsname{87.9}
\expandafter\def\csname cvhi@g2.FT|perth|5s|P2|TPR_default\endcsname{95.0}
\expandafter\def\csname cvn@g2.FT|perth|5s|P2|TPR_default\endcsname{275}
\expandafter\def\csname cvd@g2.FT|perth|5s|P2|TPR_default\endcsname{300}
\expandafter\def\csname cv@g2.FT|perth|5s|P2|presence|FPR_ub95\endcsname{0.00305}
\expandafter\def\csname cvn@g2.FT|perth|5s|P2|presence|FPR_ub95\endcsname{10}
\expandafter\def\csname cvd@g2.FT|perth|5s|P2|presence|FPR_ub95\endcsname{5{,}559}
\expandafter\def\csname cv@g2.FT|perth|5s|P2|presence|TPR_calibrated\endcsname{0.897}
\expandafter\def\csname cvlo@g2.FT|perth|5s|P2|presence|TPR_calibrated\endcsname{85.6}
\expandafter\def\csname cvhi@g2.FT|perth|5s|P2|presence|TPR_calibrated\endcsname{93.4}
\expandafter\def\csname cvn@g2.FT|perth|5s|P2|presence|TPR_calibrated\endcsname{269}
\expandafter\def\csname cvd@g2.FT|perth|5s|P2|presence|TPR_calibrated\endcsname{300}
\expandafter\def\csname cv@g2.FT|perth|5s|P3|TPR_default\endcsname{0.82}
\expandafter\def\csname cvlo@g2.FT|perth|5s|P3|TPR_default\endcsname{74.8}
\expandafter\def\csname cvhi@g2.FT|perth|5s|P3|TPR_default\endcsname{88.0}
\expandafter\def\csname cvn@g2.FT|perth|5s|P3|TPR_default\endcsname{246}
\expandafter\def\csname cvd@g2.FT|perth|5s|P3|TPR_default\endcsname{300}
\expandafter\def\csname cv@g2.FT|perth|5s|P3|presence|FPR_ub95\endcsname{0.00165}
\expandafter\def\csname cvn@g2.FT|perth|5s|P3|presence|FPR_ub95\endcsname{4}
\expandafter\def\csname cvd@g2.FT|perth|5s|P3|presence|FPR_ub95\endcsname{5{,}559}
\expandafter\def\csname cv@g2.FT|perth|5s|P3|presence|TPR_calibrated\endcsname{0.72}
\expandafter\def\csname cvlo@g2.FT|perth|5s|P3|presence|TPR_calibrated\endcsname{64.1}
\expandafter\def\csname cvhi@g2.FT|perth|5s|P3|presence|TPR_calibrated\endcsname{79.3}
\expandafter\def\csname cvn@g2.FT|perth|5s|P3|presence|TPR_calibrated\endcsname{216}
\expandafter\def\csname cvd@g2.FT|perth|5s|P3|presence|TPR_calibrated\endcsname{300}
\expandafter\def\csname cv@g2.FT|perth|5s|P4a|TPR_default\endcsname{0.387}
\expandafter\def\csname cvlo@g2.FT|perth|5s|P4a|TPR_default\endcsname{29.8}
\expandafter\def\csname cvhi@g2.FT|perth|5s|P4a|TPR_default\endcsname{47.3}
\expandafter\def\csname cvn@g2.FT|perth|5s|P4a|TPR_default\endcsname{116}
\expandafter\def\csname cvd@g2.FT|perth|5s|P4a|TPR_default\endcsname{300}
\expandafter\def\csname cv@g2.FT|perth|5s|P4a|presence|FPR_ub95\endcsname{0.000539}
\expandafter\def\csname cvn@g2.FT|perth|5s|P4a|presence|FPR_ub95\endcsname{0}
\expandafter\def\csname cvd@g2.FT|perth|5s|P4a|presence|FPR_ub95\endcsname{5{,}559}
\expandafter\def\csname cv@g2.FT|perth|5s|P4a|presence|TPR_calibrated\endcsname{0.39}
\expandafter\def\csname cvlo@g2.FT|perth|5s|P4a|presence|TPR_calibrated\endcsname{30.1}
\expandafter\def\csname cvhi@g2.FT|perth|5s|P4a|presence|TPR_calibrated\endcsname{47.5}
\expandafter\def\csname cvn@g2.FT|perth|5s|P4a|presence|TPR_calibrated\endcsname{117}
\expandafter\def\csname cvd@g2.FT|perth|5s|P4a|presence|TPR_calibrated\endcsname{300}
\expandafter\def\csname cv@g2.MECH.lpc.audioseal_base.lpc_frame.tpr\endcsname{1}
\expandafter\def\csname cvn@g2.MECH.lpc.audioseal_base.lpc_frame.tpr\endcsname{200}
\expandafter\def\csname cvd@g2.MECH.lpc.audioseal_base.lpc_frame.tpr\endcsname{200}
\expandafter\def\csname cv@g2.MECH.lpc.audioseal_base.lpc_global.tpr\endcsname{1}
\expandafter\def\csname cvn@g2.MECH.lpc.audioseal_base.lpc_global.tpr\endcsname{200}
\expandafter\def\csname cvd@g2.MECH.lpc.audioseal_base.lpc_global.tpr\endcsname{200}
\expandafter\def\csname cv@g2.MECH.lpc.audioseal_streaming.lpc_frame.tpr\endcsname{1}
\expandafter\def\csname cvn@g2.MECH.lpc.audioseal_streaming.lpc_frame.tpr\endcsname{200}
\expandafter\def\csname cvd@g2.MECH.lpc.audioseal_streaming.lpc_frame.tpr\endcsname{200}
\expandafter\def\csname cv@g2.MECH.lpc.audioseal_streaming.lpc_global.tpr\endcsname{0.98}
\expandafter\def\csname cvn@g2.MECH.lpc.audioseal_streaming.lpc_global.tpr\endcsname{196}
\expandafter\def\csname cvd@g2.MECH.lpc.audioseal_streaming.lpc_global.tpr\endcsname{200}
\expandafter\def\csname cv@g2.MECH.lpc.aware.lpc_frame.tpr\endcsname{1}
\expandafter\def\csname cvn@g2.MECH.lpc.aware.lpc_frame.tpr\endcsname{200}
\expandafter\def\csname cvd@g2.MECH.lpc.aware.lpc_frame.tpr\endcsname{200}
\expandafter\def\csname cv@g2.MECH.lpc.aware.lpc_global.tpr\endcsname{1}
\expandafter\def\csname cvn@g2.MECH.lpc.aware.lpc_global.tpr\endcsname{200}
\expandafter\def\csname cvd@g2.MECH.lpc.aware.lpc_global.tpr\endcsname{200}
\expandafter\def\csname cv@g2.MECH.lpc.craw.lpc_frame.tpr\endcsname{1}
\expandafter\def\csname cvn@g2.MECH.lpc.craw.lpc_frame.tpr\endcsname{200}
\expandafter\def\csname cvd@g2.MECH.lpc.craw.lpc_frame.tpr\endcsname{200}
\expandafter\def\csname cv@g2.MECH.lpc.craw.lpc_global.tpr\endcsname{1}
\expandafter\def\csname cvn@g2.MECH.lpc.craw.lpc_global.tpr\endcsname{200}
\expandafter\def\csname cvd@g2.MECH.lpc.craw.lpc_global.tpr\endcsname{200}
\expandafter\def\csname cv@g2.MECH.lpc.perth.lpc_frame.tpr\endcsname{1}
\expandafter\def\csname cvn@g2.MECH.lpc.perth.lpc_frame.tpr\endcsname{200}
\expandafter\def\csname cvd@g2.MECH.lpc.perth.lpc_frame.tpr\endcsname{200}
\expandafter\def\csname cv@g2.MECH.lpc.perth.lpc_global.tpr\endcsname{1}
\expandafter\def\csname cvn@g2.MECH.lpc.perth.lpc_global.tpr\endcsname{200}
\expandafter\def\csname cvd@g2.MECH.lpc.perth.lpc_global.tpr\endcsname{200}
\expandafter\def\csname cv@g2.MECH.lpc.timbre.lpc_frame.tpr\endcsname{1}
\expandafter\def\csname cvn@g2.MECH.lpc.timbre.lpc_frame.tpr\endcsname{200}
\expandafter\def\csname cvd@g2.MECH.lpc.timbre.lpc_frame.tpr\endcsname{200}
\expandafter\def\csname cv@g2.MECH.lpc.timbre.lpc_global.tpr\endcsname{1}
\expandafter\def\csname cvn@g2.MECH.lpc.timbre.lpc_global.tpr\endcsname{200}
\expandafter\def\csname cvd@g2.MECH.lpc.timbre.lpc_global.tpr\endcsname{200}
\expandafter\def\csname cv@g2.MECH.lpc.wavmark.lpc_frame.tpr\endcsname{1}
\expandafter\def\csname cvn@g2.MECH.lpc.wavmark.lpc_frame.tpr\endcsname{50}
\expandafter\def\csname cvd@g2.MECH.lpc.wavmark.lpc_frame.tpr\endcsname{50}
\expandafter\def\csname cv@g2.MECH.lpc.wavmark.lpc_global.tpr\endcsname{1}
\expandafter\def\csname cvn@g2.MECH.lpc.wavmark.lpc_global.tpr\endcsname{50}
\expandafter\def\csname cvd@g2.MECH.lpc.wavmark.lpc_global.tpr\endcsname{50}
\expandafter\def\csname cv@g2.SO.final.audioseal_base.tpr\endcsname{0}
\expandafter\def\csname cvn@g2.SO.final.audioseal_base.tpr\endcsname{0}
\expandafter\def\csname cvd@g2.SO.final.audioseal_base.tpr\endcsname{300}
\expandafter\def\csname cv@g2.SO.final.audioseal_streaming.tpr\endcsname{0}
\expandafter\def\csname cvn@g2.SO.final.audioseal_streaming.tpr\endcsname{0}
\expandafter\def\csname cvd@g2.SO.final.audioseal_streaming.tpr\endcsname{300}
\expandafter\def\csname cv@g2.SO.final.aware.tpr\endcsname{0.0367}
\expandafter\def\csname cvn@g2.SO.final.aware.tpr\endcsname{11}
\expandafter\def\csname cvd@g2.SO.final.aware.tpr\endcsname{300}
\expandafter\def\csname cv@g2.SO.final.craw.tpr\endcsname{0.963}
\expandafter\def\csname cvn@g2.SO.final.craw.tpr\endcsname{289}
\expandafter\def\csname cvd@g2.SO.final.craw.tpr\endcsname{300}
\expandafter\def\csname cv@g2.SO.final.perth.tpr\endcsname{0.153}
\expandafter\def\csname cvn@g2.SO.final.perth.tpr\endcsname{46}
\expandafter\def\csname cvd@g2.SO.final.perth.tpr\endcsname{300}
\expandafter\def\csname cv@g2.SO.final.timbre.tpr\endcsname{0.307}
\expandafter\def\csname cvn@g2.SO.final.timbre.tpr\endcsname{92}
\expandafter\def\csname cvd@g2.SO.final.timbre.tpr\endcsname{300}
\expandafter\def\csname cv@g2.SO.final.visqol_median\endcsname{3.34}
\expandafter\def\csname cvd@g2.SO.final.visqol_median\endcsname{300}
\expandafter\def\csname cv@g2.SO.final.wavmark.tpr\endcsname{0}
\expandafter\def\csname cvn@g2.SO.final.wavmark.tpr\endcsname{0}
\expandafter\def\csname cvd@g2.SO.final.wavmark.tpr\endcsname{300}
\expandafter\def\csname cv@g2.SP.transplant.audioseal_base.C0.false_accept\endcsname{0.34}
\expandafter\def\csname cvn@g2.SP.transplant.audioseal_base.C0.false_accept\endcsname{102}
\expandafter\def\csname cvd@g2.SP.transplant.audioseal_base.C0.false_accept\endcsname{300}
\expandafter\def\csname cv@g2.SP.transplant.audioseal_base.C0.host_only_accept\endcsname{0}
\expandafter\def\csname cvn@g2.SP.transplant.audioseal_base.C0.host_only_accept\endcsname{0}
\expandafter\def\csname cvd@g2.SP.transplant.audioseal_base.C0.host_only_accept\endcsname{300}
\expandafter\def\csname cv@g2.SP.transplant.audioseal_base.P1.false_accept\endcsname{0.0033}
\expandafter\def\csname cvn@g2.SP.transplant.audioseal_base.P1.false_accept\endcsname{1}
\expandafter\def\csname cvd@g2.SP.transplant.audioseal_base.P1.false_accept\endcsname{300}
\expandafter\def\csname cv@g2.SP.transplant.audioseal_base.P1.host_only_accept\endcsname{0}
\expandafter\def\csname cvn@g2.SP.transplant.audioseal_base.P1.host_only_accept\endcsname{0}
\expandafter\def\csname cvd@g2.SP.transplant.audioseal_base.P1.host_only_accept\endcsname{300}
\expandafter\def\csname cv@g2.SP.transplant.audioseal_base.P2.false_accept\endcsname{0.0167}
\expandafter\def\csname cvn@g2.SP.transplant.audioseal_base.P2.false_accept\endcsname{5}
\expandafter\def\csname cvd@g2.SP.transplant.audioseal_base.P2.false_accept\endcsname{300}
\expandafter\def\csname cv@g2.SP.transplant.audioseal_base.P2.host_only_accept\endcsname{0}
\expandafter\def\csname cvn@g2.SP.transplant.audioseal_base.P2.host_only_accept\endcsname{0}
\expandafter\def\csname cvd@g2.SP.transplant.audioseal_base.P2.host_only_accept\endcsname{300}
\expandafter\def\csname cv@g2.SP.transplant.audioseal_base.P3.false_accept\endcsname{0}
\expandafter\def\csname cvn@g2.SP.transplant.audioseal_base.P3.false_accept\endcsname{0}
\expandafter\def\csname cvd@g2.SP.transplant.audioseal_base.P3.false_accept\endcsname{300}
\expandafter\def\csname cv@g2.SP.transplant.audioseal_base.P3.host_only_accept\endcsname{0}
\expandafter\def\csname cvn@g2.SP.transplant.audioseal_base.P3.host_only_accept\endcsname{0}
\expandafter\def\csname cvd@g2.SP.transplant.audioseal_base.P3.host_only_accept\endcsname{300}
\expandafter\def\csname cv@g2.SP.transplant.audioseal_base.P4a.false_accept\endcsname{0}
\expandafter\def\csname cvn@g2.SP.transplant.audioseal_base.P4a.false_accept\endcsname{0}
\expandafter\def\csname cvd@g2.SP.transplant.audioseal_base.P4a.false_accept\endcsname{300}
\expandafter\def\csname cv@g2.SP.transplant.audioseal_base.P4a.host_only_accept\endcsname{0}
\expandafter\def\csname cvn@g2.SP.transplant.audioseal_base.P4a.host_only_accept\endcsname{0}
\expandafter\def\csname cvd@g2.SP.transplant.audioseal_base.P4a.host_only_accept\endcsname{300}
\expandafter\def\csname cv@g2.SP.transplant.audioseal_streaming.C0.false_accept\endcsname{0.993}
\expandafter\def\csname cvn@g2.SP.transplant.audioseal_streaming.C0.false_accept\endcsname{298}
\expandafter\def\csname cvd@g2.SP.transplant.audioseal_streaming.C0.false_accept\endcsname{300}
\expandafter\def\csname cv@g2.SP.transplant.audioseal_streaming.C0.host_only_accept\endcsname{0}
\expandafter\def\csname cvn@g2.SP.transplant.audioseal_streaming.C0.host_only_accept\endcsname{0}
\expandafter\def\csname cvd@g2.SP.transplant.audioseal_streaming.C0.host_only_accept\endcsname{300}
\expandafter\def\csname cv@g2.SP.transplant.audioseal_streaming.P1.false_accept\endcsname{0}
\expandafter\def\csname cvn@g2.SP.transplant.audioseal_streaming.P1.false_accept\endcsname{0}
\expandafter\def\csname cvd@g2.SP.transplant.audioseal_streaming.P1.false_accept\endcsname{300}
\expandafter\def\csname cv@g2.SP.transplant.audioseal_streaming.P1.host_only_accept\endcsname{0}
\expandafter\def\csname cvn@g2.SP.transplant.audioseal_streaming.P1.host_only_accept\endcsname{0}
\expandafter\def\csname cvd@g2.SP.transplant.audioseal_streaming.P1.host_only_accept\endcsname{300}
\expandafter\def\csname cv@g2.SP.transplant.audioseal_streaming.P2.false_accept\endcsname{0.57}
\expandafter\def\csname cvn@g2.SP.transplant.audioseal_streaming.P2.false_accept\endcsname{171}
\expandafter\def\csname cvd@g2.SP.transplant.audioseal_streaming.P2.false_accept\endcsname{300}
\expandafter\def\csname cv@g2.SP.transplant.audioseal_streaming.P2.host_only_accept\endcsname{0}
\expandafter\def\csname cvn@g2.SP.transplant.audioseal_streaming.P2.host_only_accept\endcsname{0}
\expandafter\def\csname cvd@g2.SP.transplant.audioseal_streaming.P2.host_only_accept\endcsname{300}
\expandafter\def\csname cv@g2.SP.transplant.audioseal_streaming.P3.false_accept\endcsname{0}
\expandafter\def\csname cvn@g2.SP.transplant.audioseal_streaming.P3.false_accept\endcsname{0}
\expandafter\def\csname cvd@g2.SP.transplant.audioseal_streaming.P3.false_accept\endcsname{300}
\expandafter\def\csname cv@g2.SP.transplant.audioseal_streaming.P3.host_only_accept\endcsname{0}
\expandafter\def\csname cvn@g2.SP.transplant.audioseal_streaming.P3.host_only_accept\endcsname{0}
\expandafter\def\csname cvd@g2.SP.transplant.audioseal_streaming.P3.host_only_accept\endcsname{300}
\expandafter\def\csname cv@g2.SP.transplant.audioseal_streaming.P4a.false_accept\endcsname{0}
\expandafter\def\csname cvn@g2.SP.transplant.audioseal_streaming.P4a.false_accept\endcsname{0}
\expandafter\def\csname cvd@g2.SP.transplant.audioseal_streaming.P4a.false_accept\endcsname{300}
\expandafter\def\csname cv@g2.SP.transplant.audioseal_streaming.P4a.host_only_accept\endcsname{0}
\expandafter\def\csname cvn@g2.SP.transplant.audioseal_streaming.P4a.host_only_accept\endcsname{0}
\expandafter\def\csname cvd@g2.SP.transplant.audioseal_streaming.P4a.host_only_accept\endcsname{300}
\expandafter\def\csname cv@g2.SP.transplant.aware.C0.false_accept\endcsname{0}
\expandafter\def\csname cvn@g2.SP.transplant.aware.C0.false_accept\endcsname{0}
\expandafter\def\csname cvd@g2.SP.transplant.aware.C0.false_accept\endcsname{300}
\expandafter\def\csname cv@g2.SP.transplant.aware.C0.host_only_accept\endcsname{0.0033}
\expandafter\def\csname cvn@g2.SP.transplant.aware.C0.host_only_accept\endcsname{1}
\expandafter\def\csname cvd@g2.SP.transplant.aware.C0.host_only_accept\endcsname{300}
\expandafter\def\csname cv@g2.SP.transplant.aware.P1.false_accept\endcsname{0}
\expandafter\def\csname cvn@g2.SP.transplant.aware.P1.false_accept\endcsname{0}
\expandafter\def\csname cvd@g2.SP.transplant.aware.P1.false_accept\endcsname{300}
\expandafter\def\csname cv@g2.SP.transplant.aware.P1.host_only_accept\endcsname{0.0033}
\expandafter\def\csname cvn@g2.SP.transplant.aware.P1.host_only_accept\endcsname{1}
\expandafter\def\csname cvd@g2.SP.transplant.aware.P1.host_only_accept\endcsname{300}
\expandafter\def\csname cv@g2.SP.transplant.aware.P2.false_accept\endcsname{0}
\expandafter\def\csname cvn@g2.SP.transplant.aware.P2.false_accept\endcsname{0}
\expandafter\def\csname cvd@g2.SP.transplant.aware.P2.false_accept\endcsname{300}
\expandafter\def\csname cv@g2.SP.transplant.aware.P2.host_only_accept\endcsname{0}
\expandafter\def\csname cvn@g2.SP.transplant.aware.P2.host_only_accept\endcsname{0}
\expandafter\def\csname cvd@g2.SP.transplant.aware.P2.host_only_accept\endcsname{300}
\expandafter\def\csname cv@g2.SP.transplant.aware.P3.false_accept\endcsname{0}
\expandafter\def\csname cvn@g2.SP.transplant.aware.P3.false_accept\endcsname{0}
\expandafter\def\csname cvd@g2.SP.transplant.aware.P3.false_accept\endcsname{300}
\expandafter\def\csname cv@g2.SP.transplant.aware.P3.host_only_accept\endcsname{0}
\expandafter\def\csname cvn@g2.SP.transplant.aware.P3.host_only_accept\endcsname{0}
\expandafter\def\csname cvd@g2.SP.transplant.aware.P3.host_only_accept\endcsname{300}
\expandafter\def\csname cv@g2.SP.transplant.aware.P4a.false_accept\endcsname{0}
\expandafter\def\csname cvn@g2.SP.transplant.aware.P4a.false_accept\endcsname{0}
\expandafter\def\csname cvd@g2.SP.transplant.aware.P4a.false_accept\endcsname{300}
\expandafter\def\csname cv@g2.SP.transplant.aware.P4a.host_only_accept\endcsname{0}
\expandafter\def\csname cvn@g2.SP.transplant.aware.P4a.host_only_accept\endcsname{0}
\expandafter\def\csname cvd@g2.SP.transplant.aware.P4a.host_only_accept\endcsname{300}
\expandafter\def\csname cv@g2.SP.transplant.craw.C0.false_accept\endcsname{0.21}
\expandafter\def\csname cvn@g2.SP.transplant.craw.C0.false_accept\endcsname{63}
\expandafter\def\csname cvd@g2.SP.transplant.craw.C0.false_accept\endcsname{300}
\expandafter\def\csname cv@g2.SP.transplant.craw.C0.host_only_accept\endcsname{0}
\expandafter\def\csname cvn@g2.SP.transplant.craw.C0.host_only_accept\endcsname{0}
\expandafter\def\csname cvd@g2.SP.transplant.craw.C0.host_only_accept\endcsname{300}
\expandafter\def\csname cv@g2.SP.transplant.craw.P1.false_accept\endcsname{0.06}
\expandafter\def\csname cvn@g2.SP.transplant.craw.P1.false_accept\endcsname{18}
\expandafter\def\csname cvd@g2.SP.transplant.craw.P1.false_accept\endcsname{300}
\expandafter\def\csname cv@g2.SP.transplant.craw.P1.host_only_accept\endcsname{0}
\expandafter\def\csname cvn@g2.SP.transplant.craw.P1.host_only_accept\endcsname{0}
\expandafter\def\csname cvd@g2.SP.transplant.craw.P1.host_only_accept\endcsname{300}
\expandafter\def\csname cv@g2.SP.transplant.craw.P2.false_accept\endcsname{0.0433}
\expandafter\def\csname cvn@g2.SP.transplant.craw.P2.false_accept\endcsname{13}
\expandafter\def\csname cvd@g2.SP.transplant.craw.P2.false_accept\endcsname{300}
\expandafter\def\csname cv@g2.SP.transplant.craw.P2.host_only_accept\endcsname{0}
\expandafter\def\csname cvn@g2.SP.transplant.craw.P2.host_only_accept\endcsname{0}
\expandafter\def\csname cvd@g2.SP.transplant.craw.P2.host_only_accept\endcsname{300}
\expandafter\def\csname cv@g2.SP.transplant.craw.P3.false_accept\endcsname{0.01}
\expandafter\def\csname cvn@g2.SP.transplant.craw.P3.false_accept\endcsname{3}
\expandafter\def\csname cvd@g2.SP.transplant.craw.P3.false_accept\endcsname{300}
\expandafter\def\csname cv@g2.SP.transplant.craw.P3.host_only_accept\endcsname{0}
\expandafter\def\csname cvn@g2.SP.transplant.craw.P3.host_only_accept\endcsname{0}
\expandafter\def\csname cvd@g2.SP.transplant.craw.P3.host_only_accept\endcsname{300}
\expandafter\def\csname cv@g2.SP.transplant.craw.P4a.false_accept\endcsname{0.0033}
\expandafter\def\csname cvn@g2.SP.transplant.craw.P4a.false_accept\endcsname{1}
\expandafter\def\csname cvd@g2.SP.transplant.craw.P4a.false_accept\endcsname{300}
\expandafter\def\csname cv@g2.SP.transplant.craw.P4a.host_only_accept\endcsname{0}
\expandafter\def\csname cvn@g2.SP.transplant.craw.P4a.host_only_accept\endcsname{0}
\expandafter\def\csname cvd@g2.SP.transplant.craw.P4a.host_only_accept\endcsname{300}
\expandafter\def\csname cv@g2.SP.transplant.perth.C0.false_accept\endcsname{0.0333}
\expandafter\def\csname cvn@g2.SP.transplant.perth.C0.false_accept\endcsname{10}
\expandafter\def\csname cvd@g2.SP.transplant.perth.C0.false_accept\endcsname{300}
\expandafter\def\csname cv@g2.SP.transplant.perth.C0.host_only_accept\endcsname{0.02}
\expandafter\def\csname cvn@g2.SP.transplant.perth.C0.host_only_accept\endcsname{6}
\expandafter\def\csname cvd@g2.SP.transplant.perth.C0.host_only_accept\endcsname{300}
\expandafter\def\csname cv@g2.SP.transplant.perth.P1.false_accept\endcsname{0.0033}
\expandafter\def\csname cvn@g2.SP.transplant.perth.P1.false_accept\endcsname{1}
\expandafter\def\csname cvd@g2.SP.transplant.perth.P1.false_accept\endcsname{300}
\expandafter\def\csname cv@g2.SP.transplant.perth.P1.host_only_accept\endcsname{0}
\expandafter\def\csname cvn@g2.SP.transplant.perth.P1.host_only_accept\endcsname{0}
\expandafter\def\csname cvd@g2.SP.transplant.perth.P1.host_only_accept\endcsname{300}
\expandafter\def\csname cv@g2.SP.transplant.perth.P2.false_accept\endcsname{0}
\expandafter\def\csname cvn@g2.SP.transplant.perth.P2.false_accept\endcsname{0}
\expandafter\def\csname cvd@g2.SP.transplant.perth.P2.false_accept\endcsname{300}
\expandafter\def\csname cv@g2.SP.transplant.perth.P2.host_only_accept\endcsname{0}
\expandafter\def\csname cvn@g2.SP.transplant.perth.P2.host_only_accept\endcsname{0}
\expandafter\def\csname cvd@g2.SP.transplant.perth.P2.host_only_accept\endcsname{300}
\expandafter\def\csname cv@g2.SP.transplant.perth.P3.false_accept\endcsname{0.0033}
\expandafter\def\csname cvn@g2.SP.transplant.perth.P3.false_accept\endcsname{1}
\expandafter\def\csname cvd@g2.SP.transplant.perth.P3.false_accept\endcsname{300}
\expandafter\def\csname cv@g2.SP.transplant.perth.P3.host_only_accept\endcsname{0.0033}
\expandafter\def\csname cvn@g2.SP.transplant.perth.P3.host_only_accept\endcsname{1}
\expandafter\def\csname cvd@g2.SP.transplant.perth.P3.host_only_accept\endcsname{300}
\expandafter\def\csname cv@g2.SP.transplant.perth.P4a.false_accept\endcsname{0}
\expandafter\def\csname cvn@g2.SP.transplant.perth.P4a.false_accept\endcsname{0}
\expandafter\def\csname cvd@g2.SP.transplant.perth.P4a.false_accept\endcsname{300}
\expandafter\def\csname cv@g2.SP.transplant.perth.P4a.host_only_accept\endcsname{0}
\expandafter\def\csname cvn@g2.SP.transplant.perth.P4a.host_only_accept\endcsname{0}
\expandafter\def\csname cvd@g2.SP.transplant.perth.P4a.host_only_accept\endcsname{300}
\expandafter\def\csname cv@g2.SP.transplant.timbre.C0.false_accept\endcsname{0.773}
\expandafter\def\csname cvn@g2.SP.transplant.timbre.C0.false_accept\endcsname{232}
\expandafter\def\csname cvd@g2.SP.transplant.timbre.C0.false_accept\endcsname{300}
\expandafter\def\csname cv@g2.SP.transplant.timbre.C0.host_only_accept\endcsname{0}
\expandafter\def\csname cvn@g2.SP.transplant.timbre.C0.host_only_accept\endcsname{0}
\expandafter\def\csname cvd@g2.SP.transplant.timbre.C0.host_only_accept\endcsname{300}
\expandafter\def\csname cv@g2.SP.transplant.timbre.P1.false_accept\endcsname{0.36}
\expandafter\def\csname cvn@g2.SP.transplant.timbre.P1.false_accept\endcsname{108}
\expandafter\def\csname cvd@g2.SP.transplant.timbre.P1.false_accept\endcsname{300}
\expandafter\def\csname cv@g2.SP.transplant.timbre.P1.host_only_accept\endcsname{0}
\expandafter\def\csname cvn@g2.SP.transplant.timbre.P1.host_only_accept\endcsname{0}
\expandafter\def\csname cvd@g2.SP.transplant.timbre.P1.host_only_accept\endcsname{300}
\expandafter\def\csname cv@g2.SP.transplant.timbre.P2.false_accept\endcsname{0.217}
\expandafter\def\csname cvn@g2.SP.transplant.timbre.P2.false_accept\endcsname{65}
\expandafter\def\csname cvd@g2.SP.transplant.timbre.P2.false_accept\endcsname{300}
\expandafter\def\csname cv@g2.SP.transplant.timbre.P2.host_only_accept\endcsname{0.0033}
\expandafter\def\csname cvn@g2.SP.transplant.timbre.P2.host_only_accept\endcsname{1}
\expandafter\def\csname cvd@g2.SP.transplant.timbre.P2.host_only_accept\endcsname{300}
\expandafter\def\csname cv@g2.SP.transplant.timbre.P3.false_accept\endcsname{0.04}
\expandafter\def\csname cvn@g2.SP.transplant.timbre.P3.false_accept\endcsname{12}
\expandafter\def\csname cvd@g2.SP.transplant.timbre.P3.false_accept\endcsname{300}
\expandafter\def\csname cv@g2.SP.transplant.timbre.P3.host_only_accept\endcsname{0}
\expandafter\def\csname cvn@g2.SP.transplant.timbre.P3.host_only_accept\endcsname{0}
\expandafter\def\csname cvd@g2.SP.transplant.timbre.P3.host_only_accept\endcsname{300}
\expandafter\def\csname cv@g2.SP.transplant.timbre.P4a.false_accept\endcsname{0.02}
\expandafter\def\csname cvn@g2.SP.transplant.timbre.P4a.false_accept\endcsname{6}
\expandafter\def\csname cvd@g2.SP.transplant.timbre.P4a.false_accept\endcsname{300}
\expandafter\def\csname cv@g2.SP.transplant.timbre.P4a.host_only_accept\endcsname{0}
\expandafter\def\csname cvn@g2.SP.transplant.timbre.P4a.host_only_accept\endcsname{0}
\expandafter\def\csname cvd@g2.SP.transplant.timbre.P4a.host_only_accept\endcsname{300}
\expandafter\def\csname cv@g2.SP.transplant.wavmark.C0.false_accept\endcsname{0.02}
\expandafter\def\csname cvn@g2.SP.transplant.wavmark.C0.false_accept\endcsname{1}
\expandafter\def\csname cvd@g2.SP.transplant.wavmark.C0.false_accept\endcsname{50}
\expandafter\def\csname cv@g2.SP.transplant.wavmark.C0.host_only_accept\endcsname{0}
\expandafter\def\csname cvn@g2.SP.transplant.wavmark.C0.host_only_accept\endcsname{0}
\expandafter\def\csname cvd@g2.SP.transplant.wavmark.C0.host_only_accept\endcsname{50}
\expandafter\def\csname cv@g2.SP.transplant.wavmark.P1.false_accept\endcsname{0}
\expandafter\def\csname cvn@g2.SP.transplant.wavmark.P1.false_accept\endcsname{0}
\expandafter\def\csname cvd@g2.SP.transplant.wavmark.P1.false_accept\endcsname{50}
\expandafter\def\csname cv@g2.SP.transplant.wavmark.P1.host_only_accept\endcsname{0}
\expandafter\def\csname cvn@g2.SP.transplant.wavmark.P1.host_only_accept\endcsname{0}
\expandafter\def\csname cvd@g2.SP.transplant.wavmark.P1.host_only_accept\endcsname{50}
\expandafter\def\csname cv@g2.SP.transplant.wavmark.P2.false_accept\endcsname{0}
\expandafter\def\csname cvn@g2.SP.transplant.wavmark.P2.false_accept\endcsname{0}
\expandafter\def\csname cvd@g2.SP.transplant.wavmark.P2.false_accept\endcsname{50}
\expandafter\def\csname cv@g2.SP.transplant.wavmark.P2.host_only_accept\endcsname{0}
\expandafter\def\csname cvn@g2.SP.transplant.wavmark.P2.host_only_accept\endcsname{0}
\expandafter\def\csname cvd@g2.SP.transplant.wavmark.P2.host_only_accept\endcsname{50}
\expandafter\def\csname cv@g2.SP.transplant.wavmark.P3.false_accept\endcsname{0}
\expandafter\def\csname cvn@g2.SP.transplant.wavmark.P3.false_accept\endcsname{0}
\expandafter\def\csname cvd@g2.SP.transplant.wavmark.P3.false_accept\endcsname{50}
\expandafter\def\csname cv@g2.SP.transplant.wavmark.P3.host_only_accept\endcsname{0}
\expandafter\def\csname cvn@g2.SP.transplant.wavmark.P3.host_only_accept\endcsname{0}
\expandafter\def\csname cvd@g2.SP.transplant.wavmark.P3.host_only_accept\endcsname{50}
\expandafter\def\csname cv@g2.SP.transplant.wavmark.P4a.false_accept\endcsname{0}
\expandafter\def\csname cvn@g2.SP.transplant.wavmark.P4a.false_accept\endcsname{0}
\expandafter\def\csname cvd@g2.SP.transplant.wavmark.P4a.false_accept\endcsname{50}
\expandafter\def\csname cv@g2.SP.transplant.wavmark.P4a.host_only_accept\endcsname{0}
\expandafter\def\csname cvn@g2.SP.transplant.wavmark.P4a.host_only_accept\endcsname{0}
\expandafter\def\csname cvd@g2.SP.transplant.wavmark.P4a.host_only_accept\endcsname{50}
\expandafter\def\csname cv@g2.TPR_calibrated|audioseal_base_a0.5|payload16|EVS_CA132|appraisal\endcsname{0.0333}
\expandafter\def\csname cvlo@g2.TPR_calibrated|audioseal_base_a0.5|payload16|EVS_CA132|appraisal\endcsname{1.3}
\expandafter\def\csname cvhi@g2.TPR_calibrated|audioseal_base_a0.5|payload16|EVS_CA132|appraisal\endcsname{5.7}
\expandafter\def\csname cvn@g2.TPR_calibrated|audioseal_base_a0.5|payload16|EVS_CA132|appraisal\endcsname{10}
\expandafter\def\csname cvd@g2.TPR_calibrated|audioseal_base_a0.5|payload16|EVS_CA132|appraisal\endcsname{300}
\expandafter\def\csname cv@g2.TPR_calibrated|audioseal_base_a0.5|payload16|EVS_IO1265|appraisal\endcsname{0.16}
\expandafter\def\csname cvlo@g2.TPR_calibrated|audioseal_base_a0.5|payload16|EVS_IO1265|appraisal\endcsname{11.0}
\expandafter\def\csname cvhi@g2.TPR_calibrated|audioseal_base_a0.5|payload16|EVS_IO1265|appraisal\endcsname{21.8}
\expandafter\def\csname cvn@g2.TPR_calibrated|audioseal_base_a0.5|payload16|EVS_IO1265|appraisal\endcsname{48}
\expandafter\def\csname cvd@g2.TPR_calibrated|audioseal_base_a0.5|payload16|EVS_IO1265|appraisal\endcsname{300}
\expandafter\def\csname cv@g2.TPR_calibrated|audioseal_base_a0.5|payload16|EVS_SWB132|appraisal\endcsname{0.153}
\expandafter\def\csname cvlo@g2.TPR_calibrated|audioseal_base_a0.5|payload16|EVS_SWB132|appraisal\endcsname{10.4}
\expandafter\def\csname cvhi@g2.TPR_calibrated|audioseal_base_a0.5|payload16|EVS_SWB132|appraisal\endcsname{20.9}
\expandafter\def\csname cvn@g2.TPR_calibrated|audioseal_base_a0.5|payload16|EVS_SWB132|appraisal\endcsname{46}
\expandafter\def\csname cvd@g2.TPR_calibrated|audioseal_base_a0.5|payload16|EVS_SWB132|appraisal\endcsname{300}
\expandafter\def\csname cv@g2.TPR_calibrated|audioseal_base_a0.5|payload16|G729_rand3|appraisal\endcsname{0}
\expandafter\def\csname cvlo@g2.TPR_calibrated|audioseal_base_a0.5|payload16|G729_rand3|appraisal\endcsname{0.0}
\expandafter\def\csname cvhi@g2.TPR_calibrated|audioseal_base_a0.5|payload16|G729_rand3|appraisal\endcsname{0.0}
\expandafter\def\csname cvn@g2.TPR_calibrated|audioseal_base_a0.5|payload16|G729_rand3|appraisal\endcsname{0}
\expandafter\def\csname cvd@g2.TPR_calibrated|audioseal_base_a0.5|payload16|G729_rand3|appraisal\endcsname{300}
\expandafter\def\csname cv@g2.TPR_calibrated|audioseal_base_a0.5|payload16|G729|appraisal\endcsname{0}
\expandafter\def\csname cvlo@g2.TPR_calibrated|audioseal_base_a0.5|payload16|G729|appraisal\endcsname{0.0}
\expandafter\def\csname cvhi@g2.TPR_calibrated|audioseal_base_a0.5|payload16|G729|appraisal\endcsname{0.0}
\expandafter\def\csname cvn@g2.TPR_calibrated|audioseal_base_a0.5|payload16|G729|appraisal\endcsname{0}
\expandafter\def\csname cvd@g2.TPR_calibrated|audioseal_base_a0.5|payload16|G729|appraisal\endcsname{300}
\expandafter\def\csname cv@g2.TPR_calibrated|audioseal_base_a0.5|payload16|NB475|appraisal\endcsname{0}
\expandafter\def\csname cvlo@g2.TPR_calibrated|audioseal_base_a0.5|payload16|NB475|appraisal\endcsname{0.0}
\expandafter\def\csname cvhi@g2.TPR_calibrated|audioseal_base_a0.5|payload16|NB475|appraisal\endcsname{0.0}
\expandafter\def\csname cvn@g2.TPR_calibrated|audioseal_base_a0.5|payload16|NB475|appraisal\endcsname{0}
\expandafter\def\csname cvd@g2.TPR_calibrated|audioseal_base_a0.5|payload16|NB475|appraisal\endcsname{300}
\expandafter\def\csname cv@g2.TPR_calibrated|audioseal_base_a0.5|payload16|NB74|appraisal\endcsname{0}
\expandafter\def\csname cvlo@g2.TPR_calibrated|audioseal_base_a0.5|payload16|NB74|appraisal\endcsname{0.0}
\expandafter\def\csname cvhi@g2.TPR_calibrated|audioseal_base_a0.5|payload16|NB74|appraisal\endcsname{0.0}
\expandafter\def\csname cvn@g2.TPR_calibrated|audioseal_base_a0.5|payload16|NB74|appraisal\endcsname{0}
\expandafter\def\csname cvd@g2.TPR_calibrated|audioseal_base_a0.5|payload16|NB74|appraisal\endcsname{300}
\expandafter\def\csname cv@g2.TPR_calibrated|audioseal_base_a0.5|payload16|OP24_rand3_fec|appraisal\endcsname{0}
\expandafter\def\csname cvlo@g2.TPR_calibrated|audioseal_base_a0.5|payload16|OP24_rand3_fec|appraisal\endcsname{0.0}
\expandafter\def\csname cvhi@g2.TPR_calibrated|audioseal_base_a0.5|payload16|OP24_rand3_fec|appraisal\endcsname{0.0}
\expandafter\def\csname cvn@g2.TPR_calibrated|audioseal_base_a0.5|payload16|OP24_rand3_fec|appraisal\endcsname{0}
\expandafter\def\csname cvd@g2.TPR_calibrated|audioseal_base_a0.5|payload16|OP24_rand3_fec|appraisal\endcsname{300}
\expandafter\def\csname cv@g2.TPR_calibrated|audioseal_base_a0.5|payload16|P1_rand3|appraisal\endcsname{0}
\expandafter\def\csname cvlo@g2.TPR_calibrated|audioseal_base_a0.5|payload16|P1_rand3|appraisal\endcsname{0.0}
\expandafter\def\csname cvhi@g2.TPR_calibrated|audioseal_base_a0.5|payload16|P1_rand3|appraisal\endcsname{0.0}
\expandafter\def\csname cvn@g2.TPR_calibrated|audioseal_base_a0.5|payload16|P1_rand3|appraisal\endcsname{0}
\expandafter\def\csname cvd@g2.TPR_calibrated|audioseal_base_a0.5|payload16|P1_rand3|appraisal\endcsname{300}
\expandafter\def\csname cv@g2.TPR_calibrated|audioseal_base_a0.5|payload16|P2_jbm5|appraisal\endcsname{0.0867}
\expandafter\def\csname cvlo@g2.TPR_calibrated|audioseal_base_a0.5|payload16|P2_jbm5|appraisal\endcsname{5.7}
\expandafter\def\csname cvhi@g2.TPR_calibrated|audioseal_base_a0.5|payload16|P2_jbm5|appraisal\endcsname{12.2}
\expandafter\def\csname cvn@g2.TPR_calibrated|audioseal_base_a0.5|payload16|P2_jbm5|appraisal\endcsname{26}
\expandafter\def\csname cvd@g2.TPR_calibrated|audioseal_base_a0.5|payload16|P2_jbm5|appraisal\endcsname{300}
\expandafter\def\csname cv@g2.TPR_calibrated|audioseal_base_a0.5|payload16|P3_rand3|appraisal\endcsname{0}
\expandafter\def\csname cvlo@g2.TPR_calibrated|audioseal_base_a0.5|payload16|P3_rand3|appraisal\endcsname{0.0}
\expandafter\def\csname cvhi@g2.TPR_calibrated|audioseal_base_a0.5|payload16|P3_rand3|appraisal\endcsname{0.0}
\expandafter\def\csname cvn@g2.TPR_calibrated|audioseal_base_a0.5|payload16|P3_rand3|appraisal\endcsname{0}
\expandafter\def\csname cvd@g2.TPR_calibrated|audioseal_base_a0.5|payload16|P3_rand3|appraisal\endcsname{300}
\expandafter\def\csname cv@g2.TPR_calibrated|audioseal_base_a0.5|payload16|WB660|appraisal\endcsname{0}
\expandafter\def\csname cvlo@g2.TPR_calibrated|audioseal_base_a0.5|payload16|WB660|appraisal\endcsname{0.0}
\expandafter\def\csname cvhi@g2.TPR_calibrated|audioseal_base_a0.5|payload16|WB660|appraisal\endcsname{0.0}
\expandafter\def\csname cvn@g2.TPR_calibrated|audioseal_base_a0.5|payload16|WB660|appraisal\endcsname{0}
\expandafter\def\csname cvd@g2.TPR_calibrated|audioseal_base_a0.5|payload16|WB660|appraisal\endcsname{300}
\expandafter\def\csname cv@g2.TPR_calibrated|audioseal_base_a0.5|presence|EVS_CA132|appraisal\endcsname{0.0833}
\expandafter\def\csname cvlo@g2.TPR_calibrated|audioseal_base_a0.5|presence|EVS_CA132|appraisal\endcsname{4.7}
\expandafter\def\csname cvhi@g2.TPR_calibrated|audioseal_base_a0.5|presence|EVS_CA132|appraisal\endcsname{12.6}
\expandafter\def\csname cvn@g2.TPR_calibrated|audioseal_base_a0.5|presence|EVS_CA132|appraisal\endcsname{25}
\expandafter\def\csname cvd@g2.TPR_calibrated|audioseal_base_a0.5|presence|EVS_CA132|appraisal\endcsname{300}
\expandafter\def\csname cv@g2.TPR_calibrated|audioseal_base_a0.5|presence|EVS_IO1265|appraisal\endcsname{0.193}
\expandafter\def\csname cvlo@g2.TPR_calibrated|audioseal_base_a0.5|presence|EVS_IO1265|appraisal\endcsname{12.9}
\expandafter\def\csname cvhi@g2.TPR_calibrated|audioseal_base_a0.5|presence|EVS_IO1265|appraisal\endcsname{26.8}
\expandafter\def\csname cvn@g2.TPR_calibrated|audioseal_base_a0.5|presence|EVS_IO1265|appraisal\endcsname{58}
\expandafter\def\csname cvd@g2.TPR_calibrated|audioseal_base_a0.5|presence|EVS_IO1265|appraisal\endcsname{300}
\expandafter\def\csname cv@g2.TPR_calibrated|audioseal_base_a0.5|presence|EVS_SWB132|appraisal\endcsname{0.193}
\expandafter\def\csname cvlo@g2.TPR_calibrated|audioseal_base_a0.5|presence|EVS_SWB132|appraisal\endcsname{13.6}
\expandafter\def\csname cvhi@g2.TPR_calibrated|audioseal_base_a0.5|presence|EVS_SWB132|appraisal\endcsname{25.8}
\expandafter\def\csname cvn@g2.TPR_calibrated|audioseal_base_a0.5|presence|EVS_SWB132|appraisal\endcsname{58}
\expandafter\def\csname cvd@g2.TPR_calibrated|audioseal_base_a0.5|presence|EVS_SWB132|appraisal\endcsname{300}
\expandafter\def\csname cv@g2.TPR_calibrated|audioseal_base_a0.5|presence|G729_rand3|appraisal\endcsname{0}
\expandafter\def\csname cvlo@g2.TPR_calibrated|audioseal_base_a0.5|presence|G729_rand3|appraisal\endcsname{0.0}
\expandafter\def\csname cvhi@g2.TPR_calibrated|audioseal_base_a0.5|presence|G729_rand3|appraisal\endcsname{0.0}
\expandafter\def\csname cvn@g2.TPR_calibrated|audioseal_base_a0.5|presence|G729_rand3|appraisal\endcsname{0}
\expandafter\def\csname cvd@g2.TPR_calibrated|audioseal_base_a0.5|presence|G729_rand3|appraisal\endcsname{300}
\expandafter\def\csname cv@g2.TPR_calibrated|audioseal_base_a0.5|presence|G729|appraisal\endcsname{0}
\expandafter\def\csname cvlo@g2.TPR_calibrated|audioseal_base_a0.5|presence|G729|appraisal\endcsname{0.0}
\expandafter\def\csname cvhi@g2.TPR_calibrated|audioseal_base_a0.5|presence|G729|appraisal\endcsname{0.0}
\expandafter\def\csname cvn@g2.TPR_calibrated|audioseal_base_a0.5|presence|G729|appraisal\endcsname{0}
\expandafter\def\csname cvd@g2.TPR_calibrated|audioseal_base_a0.5|presence|G729|appraisal\endcsname{300}
\expandafter\def\csname cv@g2.TPR_calibrated|audioseal_base_a0.5|presence|NB475|appraisal\endcsname{0}
\expandafter\def\csname cvlo@g2.TPR_calibrated|audioseal_base_a0.5|presence|NB475|appraisal\endcsname{0.0}
\expandafter\def\csname cvhi@g2.TPR_calibrated|audioseal_base_a0.5|presence|NB475|appraisal\endcsname{0.0}
\expandafter\def\csname cvn@g2.TPR_calibrated|audioseal_base_a0.5|presence|NB475|appraisal\endcsname{0}
\expandafter\def\csname cvd@g2.TPR_calibrated|audioseal_base_a0.5|presence|NB475|appraisal\endcsname{300}
\expandafter\def\csname cv@g2.TPR_calibrated|audioseal_base_a0.5|presence|NB74|appraisal\endcsname{0}
\expandafter\def\csname cvlo@g2.TPR_calibrated|audioseal_base_a0.5|presence|NB74|appraisal\endcsname{0.0}
\expandafter\def\csname cvhi@g2.TPR_calibrated|audioseal_base_a0.5|presence|NB74|appraisal\endcsname{0.0}
\expandafter\def\csname cvn@g2.TPR_calibrated|audioseal_base_a0.5|presence|NB74|appraisal\endcsname{0}
\expandafter\def\csname cvd@g2.TPR_calibrated|audioseal_base_a0.5|presence|NB74|appraisal\endcsname{300}
\expandafter\def\csname cv@g2.TPR_calibrated|audioseal_base_a0.5|presence|OP24_rand3_fec|appraisal\endcsname{0.0533}
\expandafter\def\csname cvlo@g2.TPR_calibrated|audioseal_base_a0.5|presence|OP24_rand3_fec|appraisal\endcsname{2.7}
\expandafter\def\csname cvhi@g2.TPR_calibrated|audioseal_base_a0.5|presence|OP24_rand3_fec|appraisal\endcsname{8.3}
\expandafter\def\csname cvn@g2.TPR_calibrated|audioseal_base_a0.5|presence|OP24_rand3_fec|appraisal\endcsname{16}
\expandafter\def\csname cvd@g2.TPR_calibrated|audioseal_base_a0.5|presence|OP24_rand3_fec|appraisal\endcsname{300}
\expandafter\def\csname cv@g2.TPR_calibrated|audioseal_base_a0.5|presence|P1_rand3|appraisal\endcsname{0.0233}
\expandafter\def\csname cvlo@g2.TPR_calibrated|audioseal_base_a0.5|presence|P1_rand3|appraisal\endcsname{0.7}
\expandafter\def\csname cvhi@g2.TPR_calibrated|audioseal_base_a0.5|presence|P1_rand3|appraisal\endcsname{4.6}
\expandafter\def\csname cvn@g2.TPR_calibrated|audioseal_base_a0.5|presence|P1_rand3|appraisal\endcsname{7}
\expandafter\def\csname cvd@g2.TPR_calibrated|audioseal_base_a0.5|presence|P1_rand3|appraisal\endcsname{300}
\expandafter\def\csname cv@g2.TPR_calibrated|audioseal_base_a0.5|presence|P2_jbm5|appraisal\endcsname{0.157}
\expandafter\def\csname cvlo@g2.TPR_calibrated|audioseal_base_a0.5|presence|P2_jbm5|appraisal\endcsname{11.1}
\expandafter\def\csname cvhi@g2.TPR_calibrated|audioseal_base_a0.5|presence|P2_jbm5|appraisal\endcsname{20.6}
\expandafter\def\csname cvn@g2.TPR_calibrated|audioseal_base_a0.5|presence|P2_jbm5|appraisal\endcsname{47}
\expandafter\def\csname cvd@g2.TPR_calibrated|audioseal_base_a0.5|presence|P2_jbm5|appraisal\endcsname{300}
\expandafter\def\csname cv@g2.TPR_calibrated|audioseal_base_a0.5|presence|P3_rand3|appraisal\endcsname{0}
\expandafter\def\csname cvlo@g2.TPR_calibrated|audioseal_base_a0.5|presence|P3_rand3|appraisal\endcsname{0.0}
\expandafter\def\csname cvhi@g2.TPR_calibrated|audioseal_base_a0.5|presence|P3_rand3|appraisal\endcsname{0.0}
\expandafter\def\csname cvn@g2.TPR_calibrated|audioseal_base_a0.5|presence|P3_rand3|appraisal\endcsname{0}
\expandafter\def\csname cvd@g2.TPR_calibrated|audioseal_base_a0.5|presence|P3_rand3|appraisal\endcsname{300}
\expandafter\def\csname cv@g2.TPR_calibrated|audioseal_base_a0.5|presence|WB660|appraisal\endcsname{0.0167}
\expandafter\def\csname cvlo@g2.TPR_calibrated|audioseal_base_a0.5|presence|WB660|appraisal\endcsname{0.3}
\expandafter\def\csname cvhi@g2.TPR_calibrated|audioseal_base_a0.5|presence|WB660|appraisal\endcsname{3.0}
\expandafter\def\csname cvn@g2.TPR_calibrated|audioseal_base_a0.5|presence|WB660|appraisal\endcsname{5}
\expandafter\def\csname cvd@g2.TPR_calibrated|audioseal_base_a0.5|presence|WB660|appraisal\endcsname{300}
\expandafter\def\csname cv@g2.TPR_calibrated|audioseal_base|payload16|EVS_CA132|appraisal\endcsname{0.92}
\expandafter\def\csname cvlo@g2.TPR_calibrated|audioseal_base|payload16|EVS_CA132|appraisal\endcsname{88.1}
\expandafter\def\csname cvhi@g2.TPR_calibrated|audioseal_base|payload16|EVS_CA132|appraisal\endcsname{95.6}
\expandafter\def\csname cvn@g2.TPR_calibrated|audioseal_base|payload16|EVS_CA132|appraisal\endcsname{276}
\expandafter\def\csname cvd@g2.TPR_calibrated|audioseal_base|payload16|EVS_CA132|appraisal\endcsname{300}
\expandafter\def\csname cv@g2.TPR_calibrated|audioseal_base|payload16|EVS_IO1265|appraisal\endcsname{0.963}
\expandafter\def\csname cvlo@g2.TPR_calibrated|audioseal_base|payload16|EVS_IO1265|appraisal\endcsname{93.3}
\expandafter\def\csname cvhi@g2.TPR_calibrated|audioseal_base|payload16|EVS_IO1265|appraisal\endcsname{98.7}
\expandafter\def\csname cvn@g2.TPR_calibrated|audioseal_base|payload16|EVS_IO1265|appraisal\endcsname{289}
\expandafter\def\csname cvd@g2.TPR_calibrated|audioseal_base|payload16|EVS_IO1265|appraisal\endcsname{300}
\expandafter\def\csname cv@g2.TPR_calibrated|audioseal_base|payload16|EVS_SWB132|appraisal\endcsname{0.953}
\expandafter\def\csname cvlo@g2.TPR_calibrated|audioseal_base|payload16|EVS_SWB132|appraisal\endcsname{92.5}
\expandafter\def\csname cvhi@g2.TPR_calibrated|audioseal_base|payload16|EVS_SWB132|appraisal\endcsname{98.0}
\expandafter\def\csname cvn@g2.TPR_calibrated|audioseal_base|payload16|EVS_SWB132|appraisal\endcsname{286}
\expandafter\def\csname cvd@g2.TPR_calibrated|audioseal_base|payload16|EVS_SWB132|appraisal\endcsname{300}
\expandafter\def\csname cv@g2.TPR_calibrated|audioseal_base|payload16|G729_rand3|appraisal\endcsname{0}
\expandafter\def\csname cvlo@g2.TPR_calibrated|audioseal_base|payload16|G729_rand3|appraisal\endcsname{0.0}
\expandafter\def\csname cvhi@g2.TPR_calibrated|audioseal_base|payload16|G729_rand3|appraisal\endcsname{0.0}
\expandafter\def\csname cvn@g2.TPR_calibrated|audioseal_base|payload16|G729_rand3|appraisal\endcsname{0}
\expandafter\def\csname cvd@g2.TPR_calibrated|audioseal_base|payload16|G729_rand3|appraisal\endcsname{300}
\expandafter\def\csname cv@g2.TPR_calibrated|audioseal_base|payload16|G729|appraisal\endcsname{0}
\expandafter\def\csname cvlo@g2.TPR_calibrated|audioseal_base|payload16|G729|appraisal\endcsname{0.0}
\expandafter\def\csname cvhi@g2.TPR_calibrated|audioseal_base|payload16|G729|appraisal\endcsname{0.0}
\expandafter\def\csname cvn@g2.TPR_calibrated|audioseal_base|payload16|G729|appraisal\endcsname{0}
\expandafter\def\csname cvd@g2.TPR_calibrated|audioseal_base|payload16|G729|appraisal\endcsname{300}
\expandafter\def\csname cv@g2.TPR_calibrated|audioseal_base|payload16|NB475|appraisal\endcsname{0}
\expandafter\def\csname cvlo@g2.TPR_calibrated|audioseal_base|payload16|NB475|appraisal\endcsname{0.0}
\expandafter\def\csname cvhi@g2.TPR_calibrated|audioseal_base|payload16|NB475|appraisal\endcsname{0.0}
\expandafter\def\csname cvn@g2.TPR_calibrated|audioseal_base|payload16|NB475|appraisal\endcsname{0}
\expandafter\def\csname cvd@g2.TPR_calibrated|audioseal_base|payload16|NB475|appraisal\endcsname{300}
\expandafter\def\csname cv@g2.TPR_calibrated|audioseal_base|payload16|NB74|appraisal\endcsname{0}
\expandafter\def\csname cvlo@g2.TPR_calibrated|audioseal_base|payload16|NB74|appraisal\endcsname{0.0}
\expandafter\def\csname cvhi@g2.TPR_calibrated|audioseal_base|payload16|NB74|appraisal\endcsname{0.0}
\expandafter\def\csname cvn@g2.TPR_calibrated|audioseal_base|payload16|NB74|appraisal\endcsname{0}
\expandafter\def\csname cvd@g2.TPR_calibrated|audioseal_base|payload16|NB74|appraisal\endcsname{300}
\expandafter\def\csname cv@g2.TPR_calibrated|audioseal_base|payload16|OP24_rand3_fec|appraisal\endcsname{0}
\expandafter\def\csname cvlo@g2.TPR_calibrated|audioseal_base|payload16|OP24_rand3_fec|appraisal\endcsname{0.0}
\expandafter\def\csname cvhi@g2.TPR_calibrated|audioseal_base|payload16|OP24_rand3_fec|appraisal\endcsname{0.0}
\expandafter\def\csname cvn@g2.TPR_calibrated|audioseal_base|payload16|OP24_rand3_fec|appraisal\endcsname{0}
\expandafter\def\csname cvd@g2.TPR_calibrated|audioseal_base|payload16|OP24_rand3_fec|appraisal\endcsname{300}
\expandafter\def\csname cv@g2.TPR_calibrated|audioseal_base|payload16|P1_rand3|appraisal\endcsname{0.0067}
\expandafter\def\csname cvlo@g2.TPR_calibrated|audioseal_base|payload16|P1_rand3|appraisal\endcsname{0.0}
\expandafter\def\csname cvhi@g2.TPR_calibrated|audioseal_base|payload16|P1_rand3|appraisal\endcsname{2.0}
\expandafter\def\csname cvn@g2.TPR_calibrated|audioseal_base|payload16|P1_rand3|appraisal\endcsname{2}
\expandafter\def\csname cvd@g2.TPR_calibrated|audioseal_base|payload16|P1_rand3|appraisal\endcsname{300}
\expandafter\def\csname cv@g2.TPR_calibrated|audioseal_base|payload16|P2_jbm5|appraisal\endcsname{0.58}
\expandafter\def\csname cvlo@g2.TPR_calibrated|audioseal_base|payload16|P2_jbm5|appraisal\endcsname{52.2}
\expandafter\def\csname cvhi@g2.TPR_calibrated|audioseal_base|payload16|P2_jbm5|appraisal\endcsname{64.1}
\expandafter\def\csname cvn@g2.TPR_calibrated|audioseal_base|payload16|P2_jbm5|appraisal\endcsname{174}
\expandafter\def\csname cvd@g2.TPR_calibrated|audioseal_base|payload16|P2_jbm5|appraisal\endcsname{300}
\expandafter\def\csname cv@g2.TPR_calibrated|audioseal_base|payload16|P3_rand3|appraisal\endcsname{0}
\expandafter\def\csname cvlo@g2.TPR_calibrated|audioseal_base|payload16|P3_rand3|appraisal\endcsname{0.0}
\expandafter\def\csname cvhi@g2.TPR_calibrated|audioseal_base|payload16|P3_rand3|appraisal\endcsname{0.0}
\expandafter\def\csname cvn@g2.TPR_calibrated|audioseal_base|payload16|P3_rand3|appraisal\endcsname{0}
\expandafter\def\csname cvd@g2.TPR_calibrated|audioseal_base|payload16|P3_rand3|appraisal\endcsname{300}
\expandafter\def\csname cv@g2.TPR_calibrated|audioseal_base|payload16|WB660|appraisal\endcsname{0.0033}
\expandafter\def\csname cvlo@g2.TPR_calibrated|audioseal_base|payload16|WB660|appraisal\endcsname{0.0}
\expandafter\def\csname cvhi@g2.TPR_calibrated|audioseal_base|payload16|WB660|appraisal\endcsname{1.0}
\expandafter\def\csname cvn@g2.TPR_calibrated|audioseal_base|payload16|WB660|appraisal\endcsname{1}
\expandafter\def\csname cvd@g2.TPR_calibrated|audioseal_base|payload16|WB660|appraisal\endcsname{300}
\expandafter\def\csname cv@g2.TPR_calibrated|audioseal_base|presence|EVS_CA132|appraisal\endcsname{0.927}
\expandafter\def\csname cvlo@g2.TPR_calibrated|audioseal_base|presence|EVS_CA132|appraisal\endcsname{88.7}
\expandafter\def\csname cvhi@g2.TPR_calibrated|audioseal_base|presence|EVS_CA132|appraisal\endcsname{96.3}
\expandafter\def\csname cvn@g2.TPR_calibrated|audioseal_base|presence|EVS_CA132|appraisal\endcsname{278}
\expandafter\def\csname cvd@g2.TPR_calibrated|audioseal_base|presence|EVS_CA132|appraisal\endcsname{300}
\expandafter\def\csname cv@g2.TPR_calibrated|audioseal_base|presence|EVS_IO1265|appraisal\endcsname{0.983}
\expandafter\def\csname cvlo@g2.TPR_calibrated|audioseal_base|presence|EVS_IO1265|appraisal\endcsname{96.4}
\expandafter\def\csname cvhi@g2.TPR_calibrated|audioseal_base|presence|EVS_IO1265|appraisal\endcsname{99.7}
\expandafter\def\csname cvn@g2.TPR_calibrated|audioseal_base|presence|EVS_IO1265|appraisal\endcsname{295}
\expandafter\def\csname cvd@g2.TPR_calibrated|audioseal_base|presence|EVS_IO1265|appraisal\endcsname{300}
\expandafter\def\csname cv@g2.TPR_calibrated|audioseal_base|presence|EVS_SWB132|appraisal\endcsname{0.957}
\expandafter\def\csname cvlo@g2.TPR_calibrated|audioseal_base|presence|EVS_SWB132|appraisal\endcsname{92.6}
\expandafter\def\csname cvhi@g2.TPR_calibrated|audioseal_base|presence|EVS_SWB132|appraisal\endcsname{98.3}
\expandafter\def\csname cvn@g2.TPR_calibrated|audioseal_base|presence|EVS_SWB132|appraisal\endcsname{287}
\expandafter\def\csname cvd@g2.TPR_calibrated|audioseal_base|presence|EVS_SWB132|appraisal\endcsname{300}
\expandafter\def\csname cv@g2.TPR_calibrated|audioseal_base|presence|G729_rand3|appraisal\endcsname{0.0167}
\expandafter\def\csname cvlo@g2.TPR_calibrated|audioseal_base|presence|G729_rand3|appraisal\endcsname{0.3}
\expandafter\def\csname cvhi@g2.TPR_calibrated|audioseal_base|presence|G729_rand3|appraisal\endcsname{3.3}
\expandafter\def\csname cvn@g2.TPR_calibrated|audioseal_base|presence|G729_rand3|appraisal\endcsname{5}
\expandafter\def\csname cvd@g2.TPR_calibrated|audioseal_base|presence|G729_rand3|appraisal\endcsname{300}
\expandafter\def\csname cv@g2.TPR_calibrated|audioseal_base|presence|G729|appraisal\endcsname{0.0267}
\expandafter\def\csname cvlo@g2.TPR_calibrated|audioseal_base|presence|G729|appraisal\endcsname{1.0}
\expandafter\def\csname cvhi@g2.TPR_calibrated|audioseal_base|presence|G729|appraisal\endcsname{4.7}
\expandafter\def\csname cvn@g2.TPR_calibrated|audioseal_base|presence|G729|appraisal\endcsname{8}
\expandafter\def\csname cvd@g2.TPR_calibrated|audioseal_base|presence|G729|appraisal\endcsname{300}
\expandafter\def\csname cv@g2.TPR_calibrated|audioseal_base|presence|NB475|appraisal\endcsname{0.0033}
\expandafter\def\csname cvlo@g2.TPR_calibrated|audioseal_base|presence|NB475|appraisal\endcsname{0.0}
\expandafter\def\csname cvhi@g2.TPR_calibrated|audioseal_base|presence|NB475|appraisal\endcsname{1.0}
\expandafter\def\csname cvn@g2.TPR_calibrated|audioseal_base|presence|NB475|appraisal\endcsname{1}
\expandafter\def\csname cvd@g2.TPR_calibrated|audioseal_base|presence|NB475|appraisal\endcsname{300}
\expandafter\def\csname cv@g2.TPR_calibrated|audioseal_base|presence|NB74|appraisal\endcsname{0.04}
\expandafter\def\csname cvlo@g2.TPR_calibrated|audioseal_base|presence|NB74|appraisal\endcsname{1.7}
\expandafter\def\csname cvhi@g2.TPR_calibrated|audioseal_base|presence|NB74|appraisal\endcsname{6.3}
\expandafter\def\csname cvn@g2.TPR_calibrated|audioseal_base|presence|NB74|appraisal\endcsname{12}
\expandafter\def\csname cvd@g2.TPR_calibrated|audioseal_base|presence|NB74|appraisal\endcsname{300}
\expandafter\def\csname cv@g2.TPR_calibrated|audioseal_base|presence|OP24_rand3_fec|appraisal\endcsname{0.727}
\expandafter\def\csname cvlo@g2.TPR_calibrated|audioseal_base|presence|OP24_rand3_fec|appraisal\endcsname{66.9}
\expandafter\def\csname cvhi@g2.TPR_calibrated|audioseal_base|presence|OP24_rand3_fec|appraisal\endcsname{78.2}
\expandafter\def\csname cvn@g2.TPR_calibrated|audioseal_base|presence|OP24_rand3_fec|appraisal\endcsname{218}
\expandafter\def\csname cvd@g2.TPR_calibrated|audioseal_base|presence|OP24_rand3_fec|appraisal\endcsname{300}
\expandafter\def\csname cv@g2.TPR_calibrated|audioseal_base|presence|P1_rand3|appraisal\endcsname{0.313}
\expandafter\def\csname cvlo@g2.TPR_calibrated|audioseal_base|presence|P1_rand3|appraisal\endcsname{24.3}
\expandafter\def\csname cvhi@g2.TPR_calibrated|audioseal_base|presence|P1_rand3|appraisal\endcsname{38.5}
\expandafter\def\csname cvn@g2.TPR_calibrated|audioseal_base|presence|P1_rand3|appraisal\endcsname{94}
\expandafter\def\csname cvd@g2.TPR_calibrated|audioseal_base|presence|P1_rand3|appraisal\endcsname{300}
\expandafter\def\csname cv@g2.TPR_calibrated|audioseal_base|presence|P2_jbm5|appraisal\endcsname{0.69}
\expandafter\def\csname cvlo@g2.TPR_calibrated|audioseal_base|presence|P2_jbm5|appraisal\endcsname{63.6}
\expandafter\def\csname cvhi@g2.TPR_calibrated|audioseal_base|presence|P2_jbm5|appraisal\endcsname{74.5}
\expandafter\def\csname cvn@g2.TPR_calibrated|audioseal_base|presence|P2_jbm5|appraisal\endcsname{207}
\expandafter\def\csname cvd@g2.TPR_calibrated|audioseal_base|presence|P2_jbm5|appraisal\endcsname{300}
\expandafter\def\csname cv@g2.TPR_calibrated|audioseal_base|presence|P3_rand3|appraisal\endcsname{0.4}
\expandafter\def\csname cvlo@g2.TPR_calibrated|audioseal_base|presence|P3_rand3|appraisal\endcsname{33.7}
\expandafter\def\csname cvhi@g2.TPR_calibrated|audioseal_base|presence|P3_rand3|appraisal\endcsname{46.5}
\expandafter\def\csname cvn@g2.TPR_calibrated|audioseal_base|presence|P3_rand3|appraisal\endcsname{120}
\expandafter\def\csname cvd@g2.TPR_calibrated|audioseal_base|presence|P3_rand3|appraisal\endcsname{300}
\expandafter\def\csname cv@g2.TPR_calibrated|audioseal_base|presence|WB660|appraisal\endcsname{0.127}
\expandafter\def\csname cvlo@g2.TPR_calibrated|audioseal_base|presence|WB660|appraisal\endcsname{8.0}
\expandafter\def\csname cvhi@g2.TPR_calibrated|audioseal_base|presence|WB660|appraisal\endcsname{18.3}
\expandafter\def\csname cvn@g2.TPR_calibrated|audioseal_base|presence|WB660|appraisal\endcsname{38}
\expandafter\def\csname cvd@g2.TPR_calibrated|audioseal_base|presence|WB660|appraisal\endcsname{300}
\expandafter\def\csname cv@g2.TPR_calibrated|audioseal_streaming_a0.5|payload16|EVS_CA132|appraisal\endcsname{0}
\expandafter\def\csname cvlo@g2.TPR_calibrated|audioseal_streaming_a0.5|payload16|EVS_CA132|appraisal\endcsname{0.0}
\expandafter\def\csname cvhi@g2.TPR_calibrated|audioseal_streaming_a0.5|payload16|EVS_CA132|appraisal\endcsname{0.0}
\expandafter\def\csname cvn@g2.TPR_calibrated|audioseal_streaming_a0.5|payload16|EVS_CA132|appraisal\endcsname{0}
\expandafter\def\csname cvd@g2.TPR_calibrated|audioseal_streaming_a0.5|payload16|EVS_CA132|appraisal\endcsname{300}
\expandafter\def\csname cv@g2.TPR_calibrated|audioseal_streaming_a0.5|payload16|EVS_IO1265|appraisal\endcsname{0.187}
\expandafter\def\csname cvlo@g2.TPR_calibrated|audioseal_streaming_a0.5|payload16|EVS_IO1265|appraisal\endcsname{13.4}
\expandafter\def\csname cvhi@g2.TPR_calibrated|audioseal_streaming_a0.5|payload16|EVS_IO1265|appraisal\endcsname{24.6}
\expandafter\def\csname cvn@g2.TPR_calibrated|audioseal_streaming_a0.5|payload16|EVS_IO1265|appraisal\endcsname{56}
\expandafter\def\csname cvd@g2.TPR_calibrated|audioseal_streaming_a0.5|payload16|EVS_IO1265|appraisal\endcsname{300}
\expandafter\def\csname cv@g2.TPR_calibrated|audioseal_streaming_a0.5|payload16|EVS_SWB132|appraisal\endcsname{0.0033}
\expandafter\def\csname cvlo@g2.TPR_calibrated|audioseal_streaming_a0.5|payload16|EVS_SWB132|appraisal\endcsname{0.0}
\expandafter\def\csname cvhi@g2.TPR_calibrated|audioseal_streaming_a0.5|payload16|EVS_SWB132|appraisal\endcsname{1.0}
\expandafter\def\csname cvn@g2.TPR_calibrated|audioseal_streaming_a0.5|payload16|EVS_SWB132|appraisal\endcsname{1}
\expandafter\def\csname cvd@g2.TPR_calibrated|audioseal_streaming_a0.5|payload16|EVS_SWB132|appraisal\endcsname{300}
\expandafter\def\csname cv@g2.TPR_calibrated|audioseal_streaming_a0.5|payload16|G729_rand3|appraisal\endcsname{0}
\expandafter\def\csname cvlo@g2.TPR_calibrated|audioseal_streaming_a0.5|payload16|G729_rand3|appraisal\endcsname{0.0}
\expandafter\def\csname cvhi@g2.TPR_calibrated|audioseal_streaming_a0.5|payload16|G729_rand3|appraisal\endcsname{0.0}
\expandafter\def\csname cvn@g2.TPR_calibrated|audioseal_streaming_a0.5|payload16|G729_rand3|appraisal\endcsname{0}
\expandafter\def\csname cvd@g2.TPR_calibrated|audioseal_streaming_a0.5|payload16|G729_rand3|appraisal\endcsname{300}
\expandafter\def\csname cv@g2.TPR_calibrated|audioseal_streaming_a0.5|payload16|G729|appraisal\endcsname{0}
\expandafter\def\csname cvlo@g2.TPR_calibrated|audioseal_streaming_a0.5|payload16|G729|appraisal\endcsname{0.0}
\expandafter\def\csname cvhi@g2.TPR_calibrated|audioseal_streaming_a0.5|payload16|G729|appraisal\endcsname{0.0}
\expandafter\def\csname cvn@g2.TPR_calibrated|audioseal_streaming_a0.5|payload16|G729|appraisal\endcsname{0}
\expandafter\def\csname cvd@g2.TPR_calibrated|audioseal_streaming_a0.5|payload16|G729|appraisal\endcsname{300}
\expandafter\def\csname cv@g2.TPR_calibrated|audioseal_streaming_a0.5|payload16|NB475|appraisal\endcsname{0}
\expandafter\def\csname cvlo@g2.TPR_calibrated|audioseal_streaming_a0.5|payload16|NB475|appraisal\endcsname{0.0}
\expandafter\def\csname cvhi@g2.TPR_calibrated|audioseal_streaming_a0.5|payload16|NB475|appraisal\endcsname{0.0}
\expandafter\def\csname cvn@g2.TPR_calibrated|audioseal_streaming_a0.5|payload16|NB475|appraisal\endcsname{0}
\expandafter\def\csname cvd@g2.TPR_calibrated|audioseal_streaming_a0.5|payload16|NB475|appraisal\endcsname{300}
\expandafter\def\csname cv@g2.TPR_calibrated|audioseal_streaming_a0.5|payload16|NB74|appraisal\endcsname{0}
\expandafter\def\csname cvlo@g2.TPR_calibrated|audioseal_streaming_a0.5|payload16|NB74|appraisal\endcsname{0.0}
\expandafter\def\csname cvhi@g2.TPR_calibrated|audioseal_streaming_a0.5|payload16|NB74|appraisal\endcsname{0.0}
\expandafter\def\csname cvn@g2.TPR_calibrated|audioseal_streaming_a0.5|payload16|NB74|appraisal\endcsname{0}
\expandafter\def\csname cvd@g2.TPR_calibrated|audioseal_streaming_a0.5|payload16|NB74|appraisal\endcsname{300}
\expandafter\def\csname cv@g2.TPR_calibrated|audioseal_streaming_a0.5|payload16|OP24_rand3_fec|appraisal\endcsname{0}
\expandafter\def\csname cvlo@g2.TPR_calibrated|audioseal_streaming_a0.5|payload16|OP24_rand3_fec|appraisal\endcsname{0.0}
\expandafter\def\csname cvhi@g2.TPR_calibrated|audioseal_streaming_a0.5|payload16|OP24_rand3_fec|appraisal\endcsname{0.0}
\expandafter\def\csname cvn@g2.TPR_calibrated|audioseal_streaming_a0.5|payload16|OP24_rand3_fec|appraisal\endcsname{0}
\expandafter\def\csname cvd@g2.TPR_calibrated|audioseal_streaming_a0.5|payload16|OP24_rand3_fec|appraisal\endcsname{300}
\expandafter\def\csname cv@g2.TPR_calibrated|audioseal_streaming_a0.5|payload16|P1_rand3|appraisal\endcsname{0}
\expandafter\def\csname cvlo@g2.TPR_calibrated|audioseal_streaming_a0.5|payload16|P1_rand3|appraisal\endcsname{0.0}
\expandafter\def\csname cvhi@g2.TPR_calibrated|audioseal_streaming_a0.5|payload16|P1_rand3|appraisal\endcsname{0.0}
\expandafter\def\csname cvn@g2.TPR_calibrated|audioseal_streaming_a0.5|payload16|P1_rand3|appraisal\endcsname{0}
\expandafter\def\csname cvd@g2.TPR_calibrated|audioseal_streaming_a0.5|payload16|P1_rand3|appraisal\endcsname{300}
\expandafter\def\csname cv@g2.TPR_calibrated|audioseal_streaming_a0.5|payload16|P2_jbm5|appraisal\endcsname{0.04}
\expandafter\def\csname cvlo@g2.TPR_calibrated|audioseal_streaming_a0.5|payload16|P2_jbm5|appraisal\endcsname{2.0}
\expandafter\def\csname cvhi@g2.TPR_calibrated|audioseal_streaming_a0.5|payload16|P2_jbm5|appraisal\endcsname{6.1}
\expandafter\def\csname cvn@g2.TPR_calibrated|audioseal_streaming_a0.5|payload16|P2_jbm5|appraisal\endcsname{12}
\expandafter\def\csname cvd@g2.TPR_calibrated|audioseal_streaming_a0.5|payload16|P2_jbm5|appraisal\endcsname{300}
\expandafter\def\csname cv@g2.TPR_calibrated|audioseal_streaming_a0.5|payload16|P3_rand3|appraisal\endcsname{0}
\expandafter\def\csname cvlo@g2.TPR_calibrated|audioseal_streaming_a0.5|payload16|P3_rand3|appraisal\endcsname{0.0}
\expandafter\def\csname cvhi@g2.TPR_calibrated|audioseal_streaming_a0.5|payload16|P3_rand3|appraisal\endcsname{0.0}
\expandafter\def\csname cvn@g2.TPR_calibrated|audioseal_streaming_a0.5|payload16|P3_rand3|appraisal\endcsname{0}
\expandafter\def\csname cvd@g2.TPR_calibrated|audioseal_streaming_a0.5|payload16|P3_rand3|appraisal\endcsname{300}
\expandafter\def\csname cv@g2.TPR_calibrated|audioseal_streaming_a0.5|payload16|WB660|appraisal\endcsname{0}
\expandafter\def\csname cvlo@g2.TPR_calibrated|audioseal_streaming_a0.5|payload16|WB660|appraisal\endcsname{0.0}
\expandafter\def\csname cvhi@g2.TPR_calibrated|audioseal_streaming_a0.5|payload16|WB660|appraisal\endcsname{0.0}
\expandafter\def\csname cvn@g2.TPR_calibrated|audioseal_streaming_a0.5|payload16|WB660|appraisal\endcsname{0}
\expandafter\def\csname cvd@g2.TPR_calibrated|audioseal_streaming_a0.5|payload16|WB660|appraisal\endcsname{300}
\expandafter\def\csname cv@g2.TPR_calibrated|audioseal_streaming_a0.5|presence|EVS_CA132|appraisal\endcsname{0.0233}
\expandafter\def\csname cvlo@g2.TPR_calibrated|audioseal_streaming_a0.5|presence|EVS_CA132|appraisal\endcsname{0.3}
\expandafter\def\csname cvhi@g2.TPR_calibrated|audioseal_streaming_a0.5|presence|EVS_CA132|appraisal\endcsname{4.7}
\expandafter\def\csname cvn@g2.TPR_calibrated|audioseal_streaming_a0.5|presence|EVS_CA132|appraisal\endcsname{7}
\expandafter\def\csname cvd@g2.TPR_calibrated|audioseal_streaming_a0.5|presence|EVS_CA132|appraisal\endcsname{300}
\expandafter\def\csname cv@g2.TPR_calibrated|audioseal_streaming_a0.5|presence|EVS_IO1265|appraisal\endcsname{0.87}
\expandafter\def\csname cvlo@g2.TPR_calibrated|audioseal_streaming_a0.5|presence|EVS_IO1265|appraisal\endcsname{82.4}
\expandafter\def\csname cvhi@g2.TPR_calibrated|audioseal_streaming_a0.5|presence|EVS_IO1265|appraisal\endcsname{91.4}
\expandafter\def\csname cvn@g2.TPR_calibrated|audioseal_streaming_a0.5|presence|EVS_IO1265|appraisal\endcsname{261}
\expandafter\def\csname cvd@g2.TPR_calibrated|audioseal_streaming_a0.5|presence|EVS_IO1265|appraisal\endcsname{300}
\expandafter\def\csname cv@g2.TPR_calibrated|audioseal_streaming_a0.5|presence|EVS_SWB132|appraisal\endcsname{0.0033}
\expandafter\def\csname cvlo@g2.TPR_calibrated|audioseal_streaming_a0.5|presence|EVS_SWB132|appraisal\endcsname{0.0}
\expandafter\def\csname cvhi@g2.TPR_calibrated|audioseal_streaming_a0.5|presence|EVS_SWB132|appraisal\endcsname{1.0}
\expandafter\def\csname cvn@g2.TPR_calibrated|audioseal_streaming_a0.5|presence|EVS_SWB132|appraisal\endcsname{1}
\expandafter\def\csname cvd@g2.TPR_calibrated|audioseal_streaming_a0.5|presence|EVS_SWB132|appraisal\endcsname{300}
\expandafter\def\csname cv@g2.TPR_calibrated|audioseal_streaming_a0.5|presence|G729_rand3|appraisal\endcsname{0}
\expandafter\def\csname cvlo@g2.TPR_calibrated|audioseal_streaming_a0.5|presence|G729_rand3|appraisal\endcsname{0.0}
\expandafter\def\csname cvhi@g2.TPR_calibrated|audioseal_streaming_a0.5|presence|G729_rand3|appraisal\endcsname{0.0}
\expandafter\def\csname cvn@g2.TPR_calibrated|audioseal_streaming_a0.5|presence|G729_rand3|appraisal\endcsname{0}
\expandafter\def\csname cvd@g2.TPR_calibrated|audioseal_streaming_a0.5|presence|G729_rand3|appraisal\endcsname{300}
\expandafter\def\csname cv@g2.TPR_calibrated|audioseal_streaming_a0.5|presence|G729|appraisal\endcsname{0}
\expandafter\def\csname cvlo@g2.TPR_calibrated|audioseal_streaming_a0.5|presence|G729|appraisal\endcsname{0.0}
\expandafter\def\csname cvhi@g2.TPR_calibrated|audioseal_streaming_a0.5|presence|G729|appraisal\endcsname{0.0}
\expandafter\def\csname cvn@g2.TPR_calibrated|audioseal_streaming_a0.5|presence|G729|appraisal\endcsname{0}
\expandafter\def\csname cvd@g2.TPR_calibrated|audioseal_streaming_a0.5|presence|G729|appraisal\endcsname{300}
\expandafter\def\csname cv@g2.TPR_calibrated|audioseal_streaming_a0.5|presence|NB475|appraisal\endcsname{0}
\expandafter\def\csname cvlo@g2.TPR_calibrated|audioseal_streaming_a0.5|presence|NB475|appraisal\endcsname{0.0}
\expandafter\def\csname cvhi@g2.TPR_calibrated|audioseal_streaming_a0.5|presence|NB475|appraisal\endcsname{0.0}
\expandafter\def\csname cvn@g2.TPR_calibrated|audioseal_streaming_a0.5|presence|NB475|appraisal\endcsname{0}
\expandafter\def\csname cvd@g2.TPR_calibrated|audioseal_streaming_a0.5|presence|NB475|appraisal\endcsname{300}
\expandafter\def\csname cv@g2.TPR_calibrated|audioseal_streaming_a0.5|presence|NB74|appraisal\endcsname{0}
\expandafter\def\csname cvlo@g2.TPR_calibrated|audioseal_streaming_a0.5|presence|NB74|appraisal\endcsname{0.0}
\expandafter\def\csname cvhi@g2.TPR_calibrated|audioseal_streaming_a0.5|presence|NB74|appraisal\endcsname{0.0}
\expandafter\def\csname cvn@g2.TPR_calibrated|audioseal_streaming_a0.5|presence|NB74|appraisal\endcsname{0}
\expandafter\def\csname cvd@g2.TPR_calibrated|audioseal_streaming_a0.5|presence|NB74|appraisal\endcsname{300}
\expandafter\def\csname cv@g2.TPR_calibrated|audioseal_streaming_a0.5|presence|OP24_rand3_fec|appraisal\endcsname{0}
\expandafter\def\csname cvlo@g2.TPR_calibrated|audioseal_streaming_a0.5|presence|OP24_rand3_fec|appraisal\endcsname{0.0}
\expandafter\def\csname cvhi@g2.TPR_calibrated|audioseal_streaming_a0.5|presence|OP24_rand3_fec|appraisal\endcsname{0.0}
\expandafter\def\csname cvn@g2.TPR_calibrated|audioseal_streaming_a0.5|presence|OP24_rand3_fec|appraisal\endcsname{0}
\expandafter\def\csname cvd@g2.TPR_calibrated|audioseal_streaming_a0.5|presence|OP24_rand3_fec|appraisal\endcsname{300}
\expandafter\def\csname cv@g2.TPR_calibrated|audioseal_streaming_a0.5|presence|P1_rand3|appraisal\endcsname{0.0033}
\expandafter\def\csname cvlo@g2.TPR_calibrated|audioseal_streaming_a0.5|presence|P1_rand3|appraisal\endcsname{0.0}
\expandafter\def\csname cvhi@g2.TPR_calibrated|audioseal_streaming_a0.5|presence|P1_rand3|appraisal\endcsname{1.0}
\expandafter\def\csname cvn@g2.TPR_calibrated|audioseal_streaming_a0.5|presence|P1_rand3|appraisal\endcsname{1}
\expandafter\def\csname cvd@g2.TPR_calibrated|audioseal_streaming_a0.5|presence|P1_rand3|appraisal\endcsname{300}
\expandafter\def\csname cv@g2.TPR_calibrated|audioseal_streaming_a0.5|presence|P2_jbm5|appraisal\endcsname{0.0133}
\expandafter\def\csname cvlo@g2.TPR_calibrated|audioseal_streaming_a0.5|presence|P2_jbm5|appraisal\endcsname{0.3}
\expandafter\def\csname cvhi@g2.TPR_calibrated|audioseal_streaming_a0.5|presence|P2_jbm5|appraisal\endcsname{2.7}
\expandafter\def\csname cvn@g2.TPR_calibrated|audioseal_streaming_a0.5|presence|P2_jbm5|appraisal\endcsname{4}
\expandafter\def\csname cvd@g2.TPR_calibrated|audioseal_streaming_a0.5|presence|P2_jbm5|appraisal\endcsname{300}
\expandafter\def\csname cv@g2.TPR_calibrated|audioseal_streaming_a0.5|presence|P3_rand3|appraisal\endcsname{0}
\expandafter\def\csname cvlo@g2.TPR_calibrated|audioseal_streaming_a0.5|presence|P3_rand3|appraisal\endcsname{0.0}
\expandafter\def\csname cvhi@g2.TPR_calibrated|audioseal_streaming_a0.5|presence|P3_rand3|appraisal\endcsname{0.0}
\expandafter\def\csname cvn@g2.TPR_calibrated|audioseal_streaming_a0.5|presence|P3_rand3|appraisal\endcsname{0}
\expandafter\def\csname cvd@g2.TPR_calibrated|audioseal_streaming_a0.5|presence|P3_rand3|appraisal\endcsname{300}
\expandafter\def\csname cv@g2.TPR_calibrated|audioseal_streaming_a0.5|presence|WB660|appraisal\endcsname{0}
\expandafter\def\csname cvlo@g2.TPR_calibrated|audioseal_streaming_a0.5|presence|WB660|appraisal\endcsname{0.0}
\expandafter\def\csname cvhi@g2.TPR_calibrated|audioseal_streaming_a0.5|presence|WB660|appraisal\endcsname{0.0}
\expandafter\def\csname cvn@g2.TPR_calibrated|audioseal_streaming_a0.5|presence|WB660|appraisal\endcsname{0}
\expandafter\def\csname cvd@g2.TPR_calibrated|audioseal_streaming_a0.5|presence|WB660|appraisal\endcsname{300}
\expandafter\def\csname cv@g2.TPR_calibrated|audioseal_streaming|payload16|EVS_CA132|appraisal\endcsname{0.0433}
\expandafter\def\csname cvlo@g2.TPR_calibrated|audioseal_streaming|payload16|EVS_CA132|appraisal\endcsname{2.3}
\expandafter\def\csname cvhi@g2.TPR_calibrated|audioseal_streaming|payload16|EVS_CA132|appraisal\endcsname{6.5}
\expandafter\def\csname cvn@g2.TPR_calibrated|audioseal_streaming|payload16|EVS_CA132|appraisal\endcsname{13}
\expandafter\def\csname cvd@g2.TPR_calibrated|audioseal_streaming|payload16|EVS_CA132|appraisal\endcsname{300}
\expandafter\def\csname cv@g2.TPR_calibrated|audioseal_streaming|payload16|EVS_IO1265|appraisal\endcsname{0.823}
\expandafter\def\csname cvlo@g2.TPR_calibrated|audioseal_streaming|payload16|EVS_IO1265|appraisal\endcsname{77.9}
\expandafter\def\csname cvhi@g2.TPR_calibrated|audioseal_streaming|payload16|EVS_IO1265|appraisal\endcsname{86.7}
\expandafter\def\csname cvn@g2.TPR_calibrated|audioseal_streaming|payload16|EVS_IO1265|appraisal\endcsname{247}
\expandafter\def\csname cvd@g2.TPR_calibrated|audioseal_streaming|payload16|EVS_IO1265|appraisal\endcsname{300}
\expandafter\def\csname cv@g2.TPR_calibrated|audioseal_streaming|payload16|EVS_SWB132|appraisal\endcsname{0.05}
\expandafter\def\csname cvlo@g2.TPR_calibrated|audioseal_streaming|payload16|EVS_SWB132|appraisal\endcsname{2.4}
\expandafter\def\csname cvhi@g2.TPR_calibrated|audioseal_streaming|payload16|EVS_SWB132|appraisal\endcsname{7.8}
\expandafter\def\csname cvn@g2.TPR_calibrated|audioseal_streaming|payload16|EVS_SWB132|appraisal\endcsname{15}
\expandafter\def\csname cvd@g2.TPR_calibrated|audioseal_streaming|payload16|EVS_SWB132|appraisal\endcsname{300}
\expandafter\def\csname cv@g2.TPR_calibrated|audioseal_streaming|payload16|G729_rand3|appraisal\endcsname{0}
\expandafter\def\csname cvlo@g2.TPR_calibrated|audioseal_streaming|payload16|G729_rand3|appraisal\endcsname{0.0}
\expandafter\def\csname cvhi@g2.TPR_calibrated|audioseal_streaming|payload16|G729_rand3|appraisal\endcsname{0.0}
\expandafter\def\csname cvn@g2.TPR_calibrated|audioseal_streaming|payload16|G729_rand3|appraisal\endcsname{0}
\expandafter\def\csname cvd@g2.TPR_calibrated|audioseal_streaming|payload16|G729_rand3|appraisal\endcsname{300}
\expandafter\def\csname cv@g2.TPR_calibrated|audioseal_streaming|payload16|G729|appraisal\endcsname{0}
\expandafter\def\csname cvlo@g2.TPR_calibrated|audioseal_streaming|payload16|G729|appraisal\endcsname{0.0}
\expandafter\def\csname cvhi@g2.TPR_calibrated|audioseal_streaming|payload16|G729|appraisal\endcsname{0.0}
\expandafter\def\csname cvn@g2.TPR_calibrated|audioseal_streaming|payload16|G729|appraisal\endcsname{0}
\expandafter\def\csname cvd@g2.TPR_calibrated|audioseal_streaming|payload16|G729|appraisal\endcsname{300}
\expandafter\def\csname cv@g2.TPR_calibrated|audioseal_streaming|payload16|NB475|appraisal\endcsname{0}
\expandafter\def\csname cvlo@g2.TPR_calibrated|audioseal_streaming|payload16|NB475|appraisal\endcsname{0.0}
\expandafter\def\csname cvhi@g2.TPR_calibrated|audioseal_streaming|payload16|NB475|appraisal\endcsname{0.0}
\expandafter\def\csname cvn@g2.TPR_calibrated|audioseal_streaming|payload16|NB475|appraisal\endcsname{0}
\expandafter\def\csname cvd@g2.TPR_calibrated|audioseal_streaming|payload16|NB475|appraisal\endcsname{300}
\expandafter\def\csname cv@g2.TPR_calibrated|audioseal_streaming|payload16|NB74|appraisal\endcsname{0}
\expandafter\def\csname cvlo@g2.TPR_calibrated|audioseal_streaming|payload16|NB74|appraisal\endcsname{0.0}
\expandafter\def\csname cvhi@g2.TPR_calibrated|audioseal_streaming|payload16|NB74|appraisal\endcsname{0.0}
\expandafter\def\csname cvn@g2.TPR_calibrated|audioseal_streaming|payload16|NB74|appraisal\endcsname{0}
\expandafter\def\csname cvd@g2.TPR_calibrated|audioseal_streaming|payload16|NB74|appraisal\endcsname{300}
\expandafter\def\csname cv@g2.TPR_calibrated|audioseal_streaming|payload16|OP24_rand3_fec|appraisal\endcsname{0}
\expandafter\def\csname cvlo@g2.TPR_calibrated|audioseal_streaming|payload16|OP24_rand3_fec|appraisal\endcsname{0.0}
\expandafter\def\csname cvhi@g2.TPR_calibrated|audioseal_streaming|payload16|OP24_rand3_fec|appraisal\endcsname{0.0}
\expandafter\def\csname cvn@g2.TPR_calibrated|audioseal_streaming|payload16|OP24_rand3_fec|appraisal\endcsname{0}
\expandafter\def\csname cvd@g2.TPR_calibrated|audioseal_streaming|payload16|OP24_rand3_fec|appraisal\endcsname{300}
\expandafter\def\csname cv@g2.TPR_calibrated|audioseal_streaming|payload16|P1_rand3|appraisal\endcsname{0}
\expandafter\def\csname cvlo@g2.TPR_calibrated|audioseal_streaming|payload16|P1_rand3|appraisal\endcsname{0.0}
\expandafter\def\csname cvhi@g2.TPR_calibrated|audioseal_streaming|payload16|P1_rand3|appraisal\endcsname{0.0}
\expandafter\def\csname cvn@g2.TPR_calibrated|audioseal_streaming|payload16|P1_rand3|appraisal\endcsname{0}
\expandafter\def\csname cvd@g2.TPR_calibrated|audioseal_streaming|payload16|P1_rand3|appraisal\endcsname{300}
\expandafter\def\csname cv@g2.TPR_calibrated|audioseal_streaming|payload16|P2_jbm5|appraisal\endcsname{0.33}
\expandafter\def\csname cvlo@g2.TPR_calibrated|audioseal_streaming|payload16|P2_jbm5|appraisal\endcsname{27.2}
\expandafter\def\csname cvhi@g2.TPR_calibrated|audioseal_streaming|payload16|P2_jbm5|appraisal\endcsname{39.2}
\expandafter\def\csname cvn@g2.TPR_calibrated|audioseal_streaming|payload16|P2_jbm5|appraisal\endcsname{99}
\expandafter\def\csname cvd@g2.TPR_calibrated|audioseal_streaming|payload16|P2_jbm5|appraisal\endcsname{300}
\expandafter\def\csname cv@g2.TPR_calibrated|audioseal_streaming|payload16|P3_rand3|appraisal\endcsname{0}
\expandafter\def\csname cvlo@g2.TPR_calibrated|audioseal_streaming|payload16|P3_rand3|appraisal\endcsname{0.0}
\expandafter\def\csname cvhi@g2.TPR_calibrated|audioseal_streaming|payload16|P3_rand3|appraisal\endcsname{0.0}
\expandafter\def\csname cvn@g2.TPR_calibrated|audioseal_streaming|payload16|P3_rand3|appraisal\endcsname{0}
\expandafter\def\csname cvd@g2.TPR_calibrated|audioseal_streaming|payload16|P3_rand3|appraisal\endcsname{300}
\expandafter\def\csname cv@g2.TPR_calibrated|audioseal_streaming|payload16|WB660|appraisal\endcsname{0}
\expandafter\def\csname cvlo@g2.TPR_calibrated|audioseal_streaming|payload16|WB660|appraisal\endcsname{0.0}
\expandafter\def\csname cvhi@g2.TPR_calibrated|audioseal_streaming|payload16|WB660|appraisal\endcsname{0.0}
\expandafter\def\csname cvn@g2.TPR_calibrated|audioseal_streaming|payload16|WB660|appraisal\endcsname{0}
\expandafter\def\csname cvd@g2.TPR_calibrated|audioseal_streaming|payload16|WB660|appraisal\endcsname{300}
\expandafter\def\csname cv@g2.TPR_calibrated|audioseal_streaming|presence|EVS_CA132|appraisal\endcsname{0.33}
\expandafter\def\csname cvlo@g2.TPR_calibrated|audioseal_streaming|presence|EVS_CA132|appraisal\endcsname{26.0}
\expandafter\def\csname cvhi@g2.TPR_calibrated|audioseal_streaming|presence|EVS_CA132|appraisal\endcsname{40.7}
\expandafter\def\csname cvn@g2.TPR_calibrated|audioseal_streaming|presence|EVS_CA132|appraisal\endcsname{99}
\expandafter\def\csname cvd@g2.TPR_calibrated|audioseal_streaming|presence|EVS_CA132|appraisal\endcsname{300}
\expandafter\def\csname cv@g2.TPR_calibrated|audioseal_streaming|presence|EVS_IO1265|appraisal\endcsname{1}
\expandafter\def\csname cvlo@g2.TPR_calibrated|audioseal_streaming|presence|EVS_IO1265|appraisal\endcsname{100.0}
\expandafter\def\csname cvhi@g2.TPR_calibrated|audioseal_streaming|presence|EVS_IO1265|appraisal\endcsname{100.0}
\expandafter\def\csname cvn@g2.TPR_calibrated|audioseal_streaming|presence|EVS_IO1265|appraisal\endcsname{300}
\expandafter\def\csname cvd@g2.TPR_calibrated|audioseal_streaming|presence|EVS_IO1265|appraisal\endcsname{300}
\expandafter\def\csname cv@g2.TPR_calibrated|audioseal_streaming|presence|EVS_SWB132|appraisal\endcsname{0.24}
\expandafter\def\csname cvlo@g2.TPR_calibrated|audioseal_streaming|presence|EVS_SWB132|appraisal\endcsname{17.9}
\expandafter\def\csname cvhi@g2.TPR_calibrated|audioseal_streaming|presence|EVS_SWB132|appraisal\endcsname{30.5}
\expandafter\def\csname cvn@g2.TPR_calibrated|audioseal_streaming|presence|EVS_SWB132|appraisal\endcsname{72}
\expandafter\def\csname cvd@g2.TPR_calibrated|audioseal_streaming|presence|EVS_SWB132|appraisal\endcsname{300}
\expandafter\def\csname cv@g2.TPR_calibrated|audioseal_streaming|presence|G729_rand3|appraisal\endcsname{0}
\expandafter\def\csname cvlo@g2.TPR_calibrated|audioseal_streaming|presence|G729_rand3|appraisal\endcsname{0.0}
\expandafter\def\csname cvhi@g2.TPR_calibrated|audioseal_streaming|presence|G729_rand3|appraisal\endcsname{0.0}
\expandafter\def\csname cvn@g2.TPR_calibrated|audioseal_streaming|presence|G729_rand3|appraisal\endcsname{0}
\expandafter\def\csname cvd@g2.TPR_calibrated|audioseal_streaming|presence|G729_rand3|appraisal\endcsname{300}
\expandafter\def\csname cv@g2.TPR_calibrated|audioseal_streaming|presence|G729|appraisal\endcsname{0}
\expandafter\def\csname cvlo@g2.TPR_calibrated|audioseal_streaming|presence|G729|appraisal\endcsname{0.0}
\expandafter\def\csname cvhi@g2.TPR_calibrated|audioseal_streaming|presence|G729|appraisal\endcsname{0.0}
\expandafter\def\csname cvn@g2.TPR_calibrated|audioseal_streaming|presence|G729|appraisal\endcsname{0}
\expandafter\def\csname cvd@g2.TPR_calibrated|audioseal_streaming|presence|G729|appraisal\endcsname{300}
\expandafter\def\csname cv@g2.TPR_calibrated|audioseal_streaming|presence|NB475|appraisal\endcsname{0}
\expandafter\def\csname cvlo@g2.TPR_calibrated|audioseal_streaming|presence|NB475|appraisal\endcsname{0.0}
\expandafter\def\csname cvhi@g2.TPR_calibrated|audioseal_streaming|presence|NB475|appraisal\endcsname{0.0}
\expandafter\def\csname cvn@g2.TPR_calibrated|audioseal_streaming|presence|NB475|appraisal\endcsname{0}
\expandafter\def\csname cvd@g2.TPR_calibrated|audioseal_streaming|presence|NB475|appraisal\endcsname{300}
\expandafter\def\csname cv@g2.TPR_calibrated|audioseal_streaming|presence|NB74|appraisal\endcsname{0}
\expandafter\def\csname cvlo@g2.TPR_calibrated|audioseal_streaming|presence|NB74|appraisal\endcsname{0.0}
\expandafter\def\csname cvhi@g2.TPR_calibrated|audioseal_streaming|presence|NB74|appraisal\endcsname{0.0}
\expandafter\def\csname cvn@g2.TPR_calibrated|audioseal_streaming|presence|NB74|appraisal\endcsname{0}
\expandafter\def\csname cvd@g2.TPR_calibrated|audioseal_streaming|presence|NB74|appraisal\endcsname{300}
\expandafter\def\csname cv@g2.TPR_calibrated|audioseal_streaming|presence|OP24_rand3_fec|appraisal\endcsname{0.0033}
\expandafter\def\csname cvlo@g2.TPR_calibrated|audioseal_streaming|presence|OP24_rand3_fec|appraisal\endcsname{0.0}
\expandafter\def\csname cvhi@g2.TPR_calibrated|audioseal_streaming|presence|OP24_rand3_fec|appraisal\endcsname{1.0}
\expandafter\def\csname cvn@g2.TPR_calibrated|audioseal_streaming|presence|OP24_rand3_fec|appraisal\endcsname{1}
\expandafter\def\csname cvd@g2.TPR_calibrated|audioseal_streaming|presence|OP24_rand3_fec|appraisal\endcsname{300}
\expandafter\def\csname cv@g2.TPR_calibrated|audioseal_streaming|presence|P1_rand3|appraisal\endcsname{0.01}
\expandafter\def\csname cvlo@g2.TPR_calibrated|audioseal_streaming|presence|P1_rand3|appraisal\endcsname{0.0}
\expandafter\def\csname cvhi@g2.TPR_calibrated|audioseal_streaming|presence|P1_rand3|appraisal\endcsname{2.3}
\expandafter\def\csname cvn@g2.TPR_calibrated|audioseal_streaming|presence|P1_rand3|appraisal\endcsname{3}
\expandafter\def\csname cvd@g2.TPR_calibrated|audioseal_streaming|presence|P1_rand3|appraisal\endcsname{300}
\expandafter\def\csname cv@g2.TPR_calibrated|audioseal_streaming|presence|P2_jbm5|appraisal\endcsname{0.397}
\expandafter\def\csname cvlo@g2.TPR_calibrated|audioseal_streaming|presence|P2_jbm5|appraisal\endcsname{34.5}
\expandafter\def\csname cvhi@g2.TPR_calibrated|audioseal_streaming|presence|P2_jbm5|appraisal\endcsname{45.1}
\expandafter\def\csname cvn@g2.TPR_calibrated|audioseal_streaming|presence|P2_jbm5|appraisal\endcsname{119}
\expandafter\def\csname cvd@g2.TPR_calibrated|audioseal_streaming|presence|P2_jbm5|appraisal\endcsname{300}
\expandafter\def\csname cv@g2.TPR_calibrated|audioseal_streaming|presence|P3_rand3|appraisal\endcsname{0}
\expandafter\def\csname cvlo@g2.TPR_calibrated|audioseal_streaming|presence|P3_rand3|appraisal\endcsname{0.0}
\expandafter\def\csname cvhi@g2.TPR_calibrated|audioseal_streaming|presence|P3_rand3|appraisal\endcsname{0.0}
\expandafter\def\csname cvn@g2.TPR_calibrated|audioseal_streaming|presence|P3_rand3|appraisal\endcsname{0}
\expandafter\def\csname cvd@g2.TPR_calibrated|audioseal_streaming|presence|P3_rand3|appraisal\endcsname{300}
\expandafter\def\csname cv@g2.TPR_calibrated|audioseal_streaming|presence|WB660|appraisal\endcsname{0}
\expandafter\def\csname cvlo@g2.TPR_calibrated|audioseal_streaming|presence|WB660|appraisal\endcsname{0.0}
\expandafter\def\csname cvhi@g2.TPR_calibrated|audioseal_streaming|presence|WB660|appraisal\endcsname{0.0}
\expandafter\def\csname cvn@g2.TPR_calibrated|audioseal_streaming|presence|WB660|appraisal\endcsname{0}
\expandafter\def\csname cvd@g2.TPR_calibrated|audioseal_streaming|presence|WB660|appraisal\endcsname{300}
\expandafter\def\csname cv@g2.TPR_calibrated|aware_tol9|payload20|EVS_CA132|appraisal\endcsname{0.263}
\expandafter\def\csname cvlo@g2.TPR_calibrated|aware_tol9|payload20|EVS_CA132|appraisal\endcsname{20.9}
\expandafter\def\csname cvhi@g2.TPR_calibrated|aware_tol9|payload20|EVS_CA132|appraisal\endcsname{32.0}
\expandafter\def\csname cvn@g2.TPR_calibrated|aware_tol9|payload20|EVS_CA132|appraisal\endcsname{79}
\expandafter\def\csname cvd@g2.TPR_calibrated|aware_tol9|payload20|EVS_CA132|appraisal\endcsname{300}
\expandafter\def\csname cv@g2.TPR_calibrated|aware_tol9|payload20|EVS_IO1265|appraisal\endcsname{0.587}
\expandafter\def\csname cvlo@g2.TPR_calibrated|aware_tol9|payload20|EVS_IO1265|appraisal\endcsname{53.2}
\expandafter\def\csname cvhi@g2.TPR_calibrated|aware_tol9|payload20|EVS_IO1265|appraisal\endcsname{64.2}
\expandafter\def\csname cvn@g2.TPR_calibrated|aware_tol9|payload20|EVS_IO1265|appraisal\endcsname{176}
\expandafter\def\csname cvd@g2.TPR_calibrated|aware_tol9|payload20|EVS_IO1265|appraisal\endcsname{300}
\expandafter\def\csname cv@g2.TPR_calibrated|aware_tol9|payload20|EVS_SWB132|appraisal\endcsname{0.51}
\expandafter\def\csname cvlo@g2.TPR_calibrated|aware_tol9|payload20|EVS_SWB132|appraisal\endcsname{44.9}
\expandafter\def\csname cvhi@g2.TPR_calibrated|aware_tol9|payload20|EVS_SWB132|appraisal\endcsname{57.0}
\expandafter\def\csname cvn@g2.TPR_calibrated|aware_tol9|payload20|EVS_SWB132|appraisal\endcsname{153}
\expandafter\def\csname cvd@g2.TPR_calibrated|aware_tol9|payload20|EVS_SWB132|appraisal\endcsname{300}
\expandafter\def\csname cv@g2.TPR_calibrated|aware_tol9|payload20|G729_rand3|appraisal\endcsname{0.0767}
\expandafter\def\csname cvlo@g2.TPR_calibrated|aware_tol9|payload20|G729_rand3|appraisal\endcsname{4.7}
\expandafter\def\csname cvhi@g2.TPR_calibrated|aware_tol9|payload20|G729_rand3|appraisal\endcsname{11.0}
\expandafter\def\csname cvn@g2.TPR_calibrated|aware_tol9|payload20|G729_rand3|appraisal\endcsname{23}
\expandafter\def\csname cvd@g2.TPR_calibrated|aware_tol9|payload20|G729_rand3|appraisal\endcsname{300}
\expandafter\def\csname cv@g2.TPR_calibrated|aware_tol9|payload20|G729|appraisal\endcsname{0.0933}
\expandafter\def\csname cvlo@g2.TPR_calibrated|aware_tol9|payload20|G729|appraisal\endcsname{5.7}
\expandafter\def\csname cvhi@g2.TPR_calibrated|aware_tol9|payload20|G729|appraisal\endcsname{13.3}
\expandafter\def\csname cvn@g2.TPR_calibrated|aware_tol9|payload20|G729|appraisal\endcsname{28}
\expandafter\def\csname cvd@g2.TPR_calibrated|aware_tol9|payload20|G729|appraisal\endcsname{300}
\expandafter\def\csname cv@g2.TPR_calibrated|aware_tol9|payload20|NB475|appraisal\endcsname{0.0667}
\expandafter\def\csname cvlo@g2.TPR_calibrated|aware_tol9|payload20|NB475|appraisal\endcsname{3.7}
\expandafter\def\csname cvhi@g2.TPR_calibrated|aware_tol9|payload20|NB475|appraisal\endcsname{9.8}
\expandafter\def\csname cvn@g2.TPR_calibrated|aware_tol9|payload20|NB475|appraisal\endcsname{20}
\expandafter\def\csname cvd@g2.TPR_calibrated|aware_tol9|payload20|NB475|appraisal\endcsname{300}
\expandafter\def\csname cv@g2.TPR_calibrated|aware_tol9|payload20|NB74|appraisal\endcsname{0.173}
\expandafter\def\csname cvlo@g2.TPR_calibrated|aware_tol9|payload20|NB74|appraisal\endcsname{13.0}
\expandafter\def\csname cvhi@g2.TPR_calibrated|aware_tol9|payload20|NB74|appraisal\endcsname{21.9}
\expandafter\def\csname cvn@g2.TPR_calibrated|aware_tol9|payload20|NB74|appraisal\endcsname{52}
\expandafter\def\csname cvd@g2.TPR_calibrated|aware_tol9|payload20|NB74|appraisal\endcsname{300}
\expandafter\def\csname cv@g2.TPR_calibrated|aware_tol9|payload20|OP24_rand3_fec|appraisal\endcsname{0.917}
\expandafter\def\csname cvlo@g2.TPR_calibrated|aware_tol9|payload20|OP24_rand3_fec|appraisal\endcsname{88.6}
\expandafter\def\csname cvhi@g2.TPR_calibrated|aware_tol9|payload20|OP24_rand3_fec|appraisal\endcsname{94.6}
\expandafter\def\csname cvn@g2.TPR_calibrated|aware_tol9|payload20|OP24_rand3_fec|appraisal\endcsname{275}
\expandafter\def\csname cvd@g2.TPR_calibrated|aware_tol9|payload20|OP24_rand3_fec|appraisal\endcsname{300}
\expandafter\def\csname cv@g2.TPR_calibrated|aware_tol9|payload20|P1_rand3|appraisal\endcsname{0.48}
\expandafter\def\csname cvlo@g2.TPR_calibrated|aware_tol9|payload20|P1_rand3|appraisal\endcsname{41.6}
\expandafter\def\csname cvhi@g2.TPR_calibrated|aware_tol9|payload20|P1_rand3|appraisal\endcsname{54.0}
\expandafter\def\csname cvn@g2.TPR_calibrated|aware_tol9|payload20|P1_rand3|appraisal\endcsname{144}
\expandafter\def\csname cvd@g2.TPR_calibrated|aware_tol9|payload20|P1_rand3|appraisal\endcsname{300}
\expandafter\def\csname cv@g2.TPR_calibrated|aware_tol9|payload20|P2_jbm5|appraisal\endcsname{0.35}
\expandafter\def\csname cvlo@g2.TPR_calibrated|aware_tol9|payload20|P2_jbm5|appraisal\endcsname{29.3}
\expandafter\def\csname cvhi@g2.TPR_calibrated|aware_tol9|payload20|P2_jbm5|appraisal\endcsname{41.1}
\expandafter\def\csname cvn@g2.TPR_calibrated|aware_tol9|payload20|P2_jbm5|appraisal\endcsname{105}
\expandafter\def\csname cvd@g2.TPR_calibrated|aware_tol9|payload20|P2_jbm5|appraisal\endcsname{300}
\expandafter\def\csname cv@g2.TPR_calibrated|aware_tol9|payload20|P3_rand3|appraisal\endcsname{0.62}
\expandafter\def\csname cvlo@g2.TPR_calibrated|aware_tol9|payload20|P3_rand3|appraisal\endcsname{55.8}
\expandafter\def\csname cvhi@g2.TPR_calibrated|aware_tol9|payload20|P3_rand3|appraisal\endcsname{67.8}
\expandafter\def\csname cvn@g2.TPR_calibrated|aware_tol9|payload20|P3_rand3|appraisal\endcsname{186}
\expandafter\def\csname cvd@g2.TPR_calibrated|aware_tol9|payload20|P3_rand3|appraisal\endcsname{300}
\expandafter\def\csname cv@g2.TPR_calibrated|aware_tol9|payload20|WB660|appraisal\endcsname{0.0567}
\expandafter\def\csname cvlo@g2.TPR_calibrated|aware_tol9|payload20|WB660|appraisal\endcsname{3.0}
\expandafter\def\csname cvhi@g2.TPR_calibrated|aware_tol9|payload20|WB660|appraisal\endcsname{8.5}
\expandafter\def\csname cvn@g2.TPR_calibrated|aware_tol9|payload20|WB660|appraisal\endcsname{17}
\expandafter\def\csname cvd@g2.TPR_calibrated|aware_tol9|payload20|WB660|appraisal\endcsname{300}
\expandafter\def\csname cv@g2.TPR_calibrated|aware_tol9|presence|EVS_CA132|appraisal\endcsname{0.0633}
\expandafter\def\csname cvlo@g2.TPR_calibrated|aware_tol9|presence|EVS_CA132|appraisal\endcsname{3.3}
\expandafter\def\csname cvhi@g2.TPR_calibrated|aware_tol9|presence|EVS_CA132|appraisal\endcsname{9.7}
\expandafter\def\csname cvn@g2.TPR_calibrated|aware_tol9|presence|EVS_CA132|appraisal\endcsname{19}
\expandafter\def\csname cvd@g2.TPR_calibrated|aware_tol9|presence|EVS_CA132|appraisal\endcsname{300}
\expandafter\def\csname cv@g2.TPR_calibrated|aware_tol9|presence|EVS_IO1265|appraisal\endcsname{0.217}
\expandafter\def\csname cvlo@g2.TPR_calibrated|aware_tol9|presence|EVS_IO1265|appraisal\endcsname{16.7}
\expandafter\def\csname cvhi@g2.TPR_calibrated|aware_tol9|presence|EVS_IO1265|appraisal\endcsname{26.8}
\expandafter\def\csname cvn@g2.TPR_calibrated|aware_tol9|presence|EVS_IO1265|appraisal\endcsname{65}
\expandafter\def\csname cvd@g2.TPR_calibrated|aware_tol9|presence|EVS_IO1265|appraisal\endcsname{300}
\expandafter\def\csname cv@g2.TPR_calibrated|aware_tol9|presence|EVS_SWB132|appraisal\endcsname{0.253}
\expandafter\def\csname cvlo@g2.TPR_calibrated|aware_tol9|presence|EVS_SWB132|appraisal\endcsname{20.1}
\expandafter\def\csname cvhi@g2.TPR_calibrated|aware_tol9|presence|EVS_SWB132|appraisal\endcsname{31.1}
\expandafter\def\csname cvn@g2.TPR_calibrated|aware_tol9|presence|EVS_SWB132|appraisal\endcsname{76}
\expandafter\def\csname cvd@g2.TPR_calibrated|aware_tol9|presence|EVS_SWB132|appraisal\endcsname{300}
\expandafter\def\csname cv@g2.TPR_calibrated|aware_tol9|presence|G729_rand3|appraisal\endcsname{0.0067}
\expandafter\def\csname cvlo@g2.TPR_calibrated|aware_tol9|presence|G729_rand3|appraisal\endcsname{0.0}
\expandafter\def\csname cvhi@g2.TPR_calibrated|aware_tol9|presence|G729_rand3|appraisal\endcsname{1.7}
\expandafter\def\csname cvn@g2.TPR_calibrated|aware_tol9|presence|G729_rand3|appraisal\endcsname{2}
\expandafter\def\csname cvd@g2.TPR_calibrated|aware_tol9|presence|G729_rand3|appraisal\endcsname{300}
\expandafter\def\csname cv@g2.TPR_calibrated|aware_tol9|presence|G729|appraisal\endcsname{0.0067}
\expandafter\def\csname cvlo@g2.TPR_calibrated|aware_tol9|presence|G729|appraisal\endcsname{0.0}
\expandafter\def\csname cvhi@g2.TPR_calibrated|aware_tol9|presence|G729|appraisal\endcsname{1.7}
\expandafter\def\csname cvn@g2.TPR_calibrated|aware_tol9|presence|G729|appraisal\endcsname{2}
\expandafter\def\csname cvd@g2.TPR_calibrated|aware_tol9|presence|G729|appraisal\endcsname{300}
\expandafter\def\csname cv@g2.TPR_calibrated|aware_tol9|presence|NB475|appraisal\endcsname{0}
\expandafter\def\csname cvlo@g2.TPR_calibrated|aware_tol9|presence|NB475|appraisal\endcsname{0.0}
\expandafter\def\csname cvhi@g2.TPR_calibrated|aware_tol9|presence|NB475|appraisal\endcsname{0.0}
\expandafter\def\csname cvn@g2.TPR_calibrated|aware_tol9|presence|NB475|appraisal\endcsname{0}
\expandafter\def\csname cvd@g2.TPR_calibrated|aware_tol9|presence|NB475|appraisal\endcsname{300}
\expandafter\def\csname cv@g2.TPR_calibrated|aware_tol9|presence|NB74|appraisal\endcsname{0.01}
\expandafter\def\csname cvlo@g2.TPR_calibrated|aware_tol9|presence|NB74|appraisal\endcsname{0.0}
\expandafter\def\csname cvhi@g2.TPR_calibrated|aware_tol9|presence|NB74|appraisal\endcsname{2.3}
\expandafter\def\csname cvn@g2.TPR_calibrated|aware_tol9|presence|NB74|appraisal\endcsname{3}
\expandafter\def\csname cvd@g2.TPR_calibrated|aware_tol9|presence|NB74|appraisal\endcsname{300}
\expandafter\def\csname cv@g2.TPR_calibrated|aware_tol9|presence|OP24_rand3_fec|appraisal\endcsname{0.747}
\expandafter\def\csname cvlo@g2.TPR_calibrated|aware_tol9|presence|OP24_rand3_fec|appraisal\endcsname{69.9}
\expandafter\def\csname cvhi@g2.TPR_calibrated|aware_tol9|presence|OP24_rand3_fec|appraisal\endcsname{79.3}
\expandafter\def\csname cvn@g2.TPR_calibrated|aware_tol9|presence|OP24_rand3_fec|appraisal\endcsname{224}
\expandafter\def\csname cvd@g2.TPR_calibrated|aware_tol9|presence|OP24_rand3_fec|appraisal\endcsname{300}
\expandafter\def\csname cv@g2.TPR_calibrated|aware_tol9|presence|P1_rand3|appraisal\endcsname{0.213}
\expandafter\def\csname cvlo@g2.TPR_calibrated|aware_tol9|presence|P1_rand3|appraisal\endcsname{16.4}
\expandafter\def\csname cvhi@g2.TPR_calibrated|aware_tol9|presence|P1_rand3|appraisal\endcsname{26.6}
\expandafter\def\csname cvn@g2.TPR_calibrated|aware_tol9|presence|P1_rand3|appraisal\endcsname{64}
\expandafter\def\csname cvd@g2.TPR_calibrated|aware_tol9|presence|P1_rand3|appraisal\endcsname{300}
\expandafter\def\csname cv@g2.TPR_calibrated|aware_tol9|presence|P2_jbm5|appraisal\endcsname{0.0933}
\expandafter\def\csname cvlo@g2.TPR_calibrated|aware_tol9|presence|P2_jbm5|appraisal\endcsname{6.0}
\expandafter\def\csname cvhi@g2.TPR_calibrated|aware_tol9|presence|P2_jbm5|appraisal\endcsname{13.0}
\expandafter\def\csname cvn@g2.TPR_calibrated|aware_tol9|presence|P2_jbm5|appraisal\endcsname{28}
\expandafter\def\csname cvd@g2.TPR_calibrated|aware_tol9|presence|P2_jbm5|appraisal\endcsname{300}
\expandafter\def\csname cv@g2.TPR_calibrated|aware_tol9|presence|P3_rand3|appraisal\endcsname{0.173}
\expandafter\def\csname cvlo@g2.TPR_calibrated|aware_tol9|presence|P3_rand3|appraisal\endcsname{12.8}
\expandafter\def\csname cvhi@g2.TPR_calibrated|aware_tol9|presence|P3_rand3|appraisal\endcsname{21.9}
\expandafter\def\csname cvn@g2.TPR_calibrated|aware_tol9|presence|P3_rand3|appraisal\endcsname{52}
\expandafter\def\csname cvd@g2.TPR_calibrated|aware_tol9|presence|P3_rand3|appraisal\endcsname{300}
\expandafter\def\csname cv@g2.TPR_calibrated|aware_tol9|presence|WB660|appraisal\endcsname{0.01}
\expandafter\def\csname cvlo@g2.TPR_calibrated|aware_tol9|presence|WB660|appraisal\endcsname{0.0}
\expandafter\def\csname cvhi@g2.TPR_calibrated|aware_tol9|presence|WB660|appraisal\endcsname{2.3}
\expandafter\def\csname cvn@g2.TPR_calibrated|aware_tol9|presence|WB660|appraisal\endcsname{3}
\expandafter\def\csname cvd@g2.TPR_calibrated|aware_tol9|presence|WB660|appraisal\endcsname{300}
\expandafter\def\csname cv@g2.TPR_calibrated|aware|payload20|EVS_CA132|appraisal\endcsname{0.46}
\expandafter\def\csname cvlo@g2.TPR_calibrated|aware|payload20|EVS_CA132|appraisal\endcsname{40.3}
\expandafter\def\csname cvhi@g2.TPR_calibrated|aware|payload20|EVS_CA132|appraisal\endcsname{51.7}
\expandafter\def\csname cvn@g2.TPR_calibrated|aware|payload20|EVS_CA132|appraisal\endcsname{138}
\expandafter\def\csname cvd@g2.TPR_calibrated|aware|payload20|EVS_CA132|appraisal\endcsname{300}
\expandafter\def\csname cv@g2.TPR_calibrated|aware|payload20|EVS_IO1265|appraisal\endcsname{0.823}
\expandafter\def\csname cvlo@g2.TPR_calibrated|aware|payload20|EVS_IO1265|appraisal\endcsname{77.9}
\expandafter\def\csname cvhi@g2.TPR_calibrated|aware|payload20|EVS_IO1265|appraisal\endcsname{86.4}
\expandafter\def\csname cvn@g2.TPR_calibrated|aware|payload20|EVS_IO1265|appraisal\endcsname{247}
\expandafter\def\csname cvd@g2.TPR_calibrated|aware|payload20|EVS_IO1265|appraisal\endcsname{300}
\expandafter\def\csname cv@g2.TPR_calibrated|aware|payload20|EVS_SWB132|appraisal\endcsname{0.737}
\expandafter\def\csname cvlo@g2.TPR_calibrated|aware|payload20|EVS_SWB132|appraisal\endcsname{68.2}
\expandafter\def\csname cvhi@g2.TPR_calibrated|aware|payload20|EVS_SWB132|appraisal\endcsname{79.0}
\expandafter\def\csname cvn@g2.TPR_calibrated|aware|payload20|EVS_SWB132|appraisal\endcsname{221}
\expandafter\def\csname cvd@g2.TPR_calibrated|aware|payload20|EVS_SWB132|appraisal\endcsname{300}
\expandafter\def\csname cv@g2.TPR_calibrated|aware|payload20|G729_rand3|appraisal\endcsname{0.207}
\expandafter\def\csname cvlo@g2.TPR_calibrated|aware|payload20|G729_rand3|appraisal\endcsname{16.1}
\expandafter\def\csname cvhi@g2.TPR_calibrated|aware|payload20|G729_rand3|appraisal\endcsname{25.5}
\expandafter\def\csname cvn@g2.TPR_calibrated|aware|payload20|G729_rand3|appraisal\endcsname{62}
\expandafter\def\csname cvd@g2.TPR_calibrated|aware|payload20|G729_rand3|appraisal\endcsname{300}
\expandafter\def\csname cv@g2.TPR_calibrated|aware|payload20|G729|appraisal\endcsname{0.257}
\expandafter\def\csname cvlo@g2.TPR_calibrated|aware|payload20|G729|appraisal\endcsname{20.5}
\expandafter\def\csname cvhi@g2.TPR_calibrated|aware|payload20|G729|appraisal\endcsname{31.5}
\expandafter\def\csname cvn@g2.TPR_calibrated|aware|payload20|G729|appraisal\endcsname{77}
\expandafter\def\csname cvd@g2.TPR_calibrated|aware|payload20|G729|appraisal\endcsname{300}
\expandafter\def\csname cv@g2.TPR_calibrated|aware|payload20|NB475|appraisal\endcsname{0.117}
\expandafter\def\csname cvlo@g2.TPR_calibrated|aware|payload20|NB475|appraisal\endcsname{8.0}
\expandafter\def\csname cvhi@g2.TPR_calibrated|aware|payload20|NB475|appraisal\endcsname{15.6}
\expandafter\def\csname cvn@g2.TPR_calibrated|aware|payload20|NB475|appraisal\endcsname{35}
\expandafter\def\csname cvd@g2.TPR_calibrated|aware|payload20|NB475|appraisal\endcsname{300}
\expandafter\def\csname cv@g2.TPR_calibrated|aware|payload20|NB74|appraisal\endcsname{0.293}
\expandafter\def\csname cvlo@g2.TPR_calibrated|aware|payload20|NB74|appraisal\endcsname{23.3}
\expandafter\def\csname cvhi@g2.TPR_calibrated|aware|payload20|NB74|appraisal\endcsname{35.3}
\expandafter\def\csname cvn@g2.TPR_calibrated|aware|payload20|NB74|appraisal\endcsname{88}
\expandafter\def\csname cvd@g2.TPR_calibrated|aware|payload20|NB74|appraisal\endcsname{300}
\expandafter\def\csname cv@g2.TPR_calibrated|aware|payload20|OP24_rand3_fec|appraisal\endcsname{0.99}
\expandafter\def\csname cvlo@g2.TPR_calibrated|aware|payload20|OP24_rand3_fec|appraisal\endcsname{97.7}
\expandafter\def\csname cvhi@g2.TPR_calibrated|aware|payload20|OP24_rand3_fec|appraisal\endcsname{100.0}
\expandafter\def\csname cvn@g2.TPR_calibrated|aware|payload20|OP24_rand3_fec|appraisal\endcsname{297}
\expandafter\def\csname cvd@g2.TPR_calibrated|aware|payload20|OP24_rand3_fec|appraisal\endcsname{300}
\expandafter\def\csname cv@g2.TPR_calibrated|aware|payload20|P1_rand3|appraisal\endcsname{0.787}
\expandafter\def\csname cvlo@g2.TPR_calibrated|aware|payload20|P1_rand3|appraisal\endcsname{74.4}
\expandafter\def\csname cvhi@g2.TPR_calibrated|aware|payload20|P1_rand3|appraisal\endcsname{83.2}
\expandafter\def\csname cvn@g2.TPR_calibrated|aware|payload20|P1_rand3|appraisal\endcsname{236}
\expandafter\def\csname cvd@g2.TPR_calibrated|aware|payload20|P1_rand3|appraisal\endcsname{300}
\expandafter\def\csname cv@g2.TPR_calibrated|aware|payload20|P2_jbm5|appraisal\endcsname{0.62}
\expandafter\def\csname cvlo@g2.TPR_calibrated|aware|payload20|P2_jbm5|appraisal\endcsname{56.5}
\expandafter\def\csname cvhi@g2.TPR_calibrated|aware|payload20|P2_jbm5|appraisal\endcsname{67.3}
\expandafter\def\csname cvn@g2.TPR_calibrated|aware|payload20|P2_jbm5|appraisal\endcsname{186}
\expandafter\def\csname cvd@g2.TPR_calibrated|aware|payload20|P2_jbm5|appraisal\endcsname{300}
\expandafter\def\csname cv@g2.TPR_calibrated|aware|payload20|P3_rand3|appraisal\endcsname{0.847}
\expandafter\def\csname cvlo@g2.TPR_calibrated|aware|payload20|P3_rand3|appraisal\endcsname{80.5}
\expandafter\def\csname cvhi@g2.TPR_calibrated|aware|payload20|P3_rand3|appraisal\endcsname{88.6}
\expandafter\def\csname cvn@g2.TPR_calibrated|aware|payload20|P3_rand3|appraisal\endcsname{254}
\expandafter\def\csname cvd@g2.TPR_calibrated|aware|payload20|P3_rand3|appraisal\endcsname{300}
\expandafter\def\csname cv@g2.TPR_calibrated|aware|payload20|WB660|appraisal\endcsname{0.13}
\expandafter\def\csname cvlo@g2.TPR_calibrated|aware|payload20|WB660|appraisal\endcsname{9.3}
\expandafter\def\csname cvhi@g2.TPR_calibrated|aware|payload20|WB660|appraisal\endcsname{17.0}
\expandafter\def\csname cvn@g2.TPR_calibrated|aware|payload20|WB660|appraisal\endcsname{39}
\expandafter\def\csname cvd@g2.TPR_calibrated|aware|payload20|WB660|appraisal\endcsname{300}
\expandafter\def\csname cv@g2.TPR_calibrated|aware|presence|EVS_CA132|appraisal\endcsname{0.25}
\expandafter\def\csname cvlo@g2.TPR_calibrated|aware|presence|EVS_CA132|appraisal\endcsname{19.9}
\expandafter\def\csname cvhi@g2.TPR_calibrated|aware|presence|EVS_CA132|appraisal\endcsname{30.3}
\expandafter\def\csname cvn@g2.TPR_calibrated|aware|presence|EVS_CA132|appraisal\endcsname{75}
\expandafter\def\csname cvd@g2.TPR_calibrated|aware|presence|EVS_CA132|appraisal\endcsname{300}
\expandafter\def\csname cv@g2.TPR_calibrated|aware|presence|EVS_IO1265|appraisal\endcsname{0.747}
\expandafter\def\csname cvlo@g2.TPR_calibrated|aware|presence|EVS_IO1265|appraisal\endcsname{69.1}
\expandafter\def\csname cvhi@g2.TPR_calibrated|aware|presence|EVS_IO1265|appraisal\endcsname{80.3}
\expandafter\def\csname cvn@g2.TPR_calibrated|aware|presence|EVS_IO1265|appraisal\endcsname{224}
\expandafter\def\csname cvd@g2.TPR_calibrated|aware|presence|EVS_IO1265|appraisal\endcsname{300}
\expandafter\def\csname cv@g2.TPR_calibrated|aware|presence|EVS_SWB132|appraisal\endcsname{0.67}
\expandafter\def\csname cvlo@g2.TPR_calibrated|aware|presence|EVS_SWB132|appraisal\endcsname{60.4}
\expandafter\def\csname cvhi@g2.TPR_calibrated|aware|presence|EVS_SWB132|appraisal\endcsname{73.6}
\expandafter\def\csname cvn@g2.TPR_calibrated|aware|presence|EVS_SWB132|appraisal\endcsname{201}
\expandafter\def\csname cvd@g2.TPR_calibrated|aware|presence|EVS_SWB132|appraisal\endcsname{300}
\expandafter\def\csname cv@g2.TPR_calibrated|aware|presence|G729_rand3|appraisal\endcsname{0.0533}
\expandafter\def\csname cvlo@g2.TPR_calibrated|aware|presence|G729_rand3|appraisal\endcsname{3.0}
\expandafter\def\csname cvhi@g2.TPR_calibrated|aware|presence|G729_rand3|appraisal\endcsname{8.0}
\expandafter\def\csname cvn@g2.TPR_calibrated|aware|presence|G729_rand3|appraisal\endcsname{16}
\expandafter\def\csname cvd@g2.TPR_calibrated|aware|presence|G729_rand3|appraisal\endcsname{300}
\expandafter\def\csname cv@g2.TPR_calibrated|aware|presence|G729|appraisal\endcsname{0.0633}
\expandafter\def\csname cvlo@g2.TPR_calibrated|aware|presence|G729|appraisal\endcsname{3.7}
\expandafter\def\csname cvhi@g2.TPR_calibrated|aware|presence|G729|appraisal\endcsname{9.2}
\expandafter\def\csname cvn@g2.TPR_calibrated|aware|presence|G729|appraisal\endcsname{19}
\expandafter\def\csname cvd@g2.TPR_calibrated|aware|presence|G729|appraisal\endcsname{300}
\expandafter\def\csname cv@g2.TPR_calibrated|aware|presence|NB475|appraisal\endcsname{0.0033}
\expandafter\def\csname cvlo@g2.TPR_calibrated|aware|presence|NB475|appraisal\endcsname{0.0}
\expandafter\def\csname cvhi@g2.TPR_calibrated|aware|presence|NB475|appraisal\endcsname{1.0}
\expandafter\def\csname cvn@g2.TPR_calibrated|aware|presence|NB475|appraisal\endcsname{1}
\expandafter\def\csname cvd@g2.TPR_calibrated|aware|presence|NB475|appraisal\endcsname{300}
\expandafter\def\csname cv@g2.TPR_calibrated|aware|presence|NB74|appraisal\endcsname{0.0667}
\expandafter\def\csname cvlo@g2.TPR_calibrated|aware|presence|NB74|appraisal\endcsname{3.6}
\expandafter\def\csname cvhi@g2.TPR_calibrated|aware|presence|NB74|appraisal\endcsname{10.0}
\expandafter\def\csname cvn@g2.TPR_calibrated|aware|presence|NB74|appraisal\endcsname{20}
\expandafter\def\csname cvd@g2.TPR_calibrated|aware|presence|NB74|appraisal\endcsname{300}
\expandafter\def\csname cv@g2.TPR_calibrated|aware|presence|OP24_rand3_fec|appraisal\endcsname{0.987}
\expandafter\def\csname cvlo@g2.TPR_calibrated|aware|presence|OP24_rand3_fec|appraisal\endcsname{97.3}
\expandafter\def\csname cvhi@g2.TPR_calibrated|aware|presence|OP24_rand3_fec|appraisal\endcsname{99.7}
\expandafter\def\csname cvn@g2.TPR_calibrated|aware|presence|OP24_rand3_fec|appraisal\endcsname{296}
\expandafter\def\csname cvd@g2.TPR_calibrated|aware|presence|OP24_rand3_fec|appraisal\endcsname{300}
\expandafter\def\csname cv@g2.TPR_calibrated|aware|presence|P1_rand3|appraisal\endcsname{0.683}
\expandafter\def\csname cvlo@g2.TPR_calibrated|aware|presence|P1_rand3|appraisal\endcsname{62.8}
\expandafter\def\csname cvhi@g2.TPR_calibrated|aware|presence|P1_rand3|appraisal\endcsname{73.9}
\expandafter\def\csname cvn@g2.TPR_calibrated|aware|presence|P1_rand3|appraisal\endcsname{205}
\expandafter\def\csname cvd@g2.TPR_calibrated|aware|presence|P1_rand3|appraisal\endcsname{300}
\expandafter\def\csname cv@g2.TPR_calibrated|aware|presence|P2_jbm5|appraisal\endcsname{0.437}
\expandafter\def\csname cvlo@g2.TPR_calibrated|aware|presence|P2_jbm5|appraisal\endcsname{36.7}
\expandafter\def\csname cvhi@g2.TPR_calibrated|aware|presence|P2_jbm5|appraisal\endcsname{50.2}
\expandafter\def\csname cvn@g2.TPR_calibrated|aware|presence|P2_jbm5|appraisal\endcsname{131}
\expandafter\def\csname cvd@g2.TPR_calibrated|aware|presence|P2_jbm5|appraisal\endcsname{300}
\expandafter\def\csname cv@g2.TPR_calibrated|aware|presence|P3_rand3|appraisal\endcsname{0.587}
\expandafter\def\csname cvlo@g2.TPR_calibrated|aware|presence|P3_rand3|appraisal\endcsname{52.3}
\expandafter\def\csname cvhi@g2.TPR_calibrated|aware|presence|P3_rand3|appraisal\endcsname{65.0}
\expandafter\def\csname cvn@g2.TPR_calibrated|aware|presence|P3_rand3|appraisal\endcsname{176}
\expandafter\def\csname cvd@g2.TPR_calibrated|aware|presence|P3_rand3|appraisal\endcsname{300}
\expandafter\def\csname cv@g2.TPR_calibrated|aware|presence|WB660|appraisal\endcsname{0.02}
\expandafter\def\csname cvlo@g2.TPR_calibrated|aware|presence|WB660|appraisal\endcsname{0.7}
\expandafter\def\csname cvhi@g2.TPR_calibrated|aware|presence|WB660|appraisal\endcsname{3.7}
\expandafter\def\csname cvn@g2.TPR_calibrated|aware|presence|WB660|appraisal\endcsname{6}
\expandafter\def\csname cvd@g2.TPR_calibrated|aware|presence|WB660|appraisal\endcsname{300}
\expandafter\def\csname cv@g2.TPR_calibrated|craw|payload10|EVS_CA132|appraisal\endcsname{1}
\expandafter\def\csname cvlo@g2.TPR_calibrated|craw|payload10|EVS_CA132|appraisal\endcsname{100.0}
\expandafter\def\csname cvhi@g2.TPR_calibrated|craw|payload10|EVS_CA132|appraisal\endcsname{100.0}
\expandafter\def\csname cvn@g2.TPR_calibrated|craw|payload10|EVS_CA132|appraisal\endcsname{300}
\expandafter\def\csname cvd@g2.TPR_calibrated|craw|payload10|EVS_CA132|appraisal\endcsname{300}
\expandafter\def\csname cv@g2.TPR_calibrated|craw|payload10|EVS_IO1265|appraisal\endcsname{0}
\expandafter\def\csname cvlo@g2.TPR_calibrated|craw|payload10|EVS_IO1265|appraisal\endcsname{0.0}
\expandafter\def\csname cvhi@g2.TPR_calibrated|craw|payload10|EVS_IO1265|appraisal\endcsname{0.0}
\expandafter\def\csname cvn@g2.TPR_calibrated|craw|payload10|EVS_IO1265|appraisal\endcsname{0}
\expandafter\def\csname cvd@g2.TPR_calibrated|craw|payload10|EVS_IO1265|appraisal\endcsname{300}
\expandafter\def\csname cv@g2.TPR_calibrated|craw|payload10|EVS_SWB132|appraisal\endcsname{0}
\expandafter\def\csname cvlo@g2.TPR_calibrated|craw|payload10|EVS_SWB132|appraisal\endcsname{0.0}
\expandafter\def\csname cvhi@g2.TPR_calibrated|craw|payload10|EVS_SWB132|appraisal\endcsname{0.0}
\expandafter\def\csname cvn@g2.TPR_calibrated|craw|payload10|EVS_SWB132|appraisal\endcsname{0}
\expandafter\def\csname cvd@g2.TPR_calibrated|craw|payload10|EVS_SWB132|appraisal\endcsname{300}
\expandafter\def\csname cv@g2.TPR_calibrated|craw|payload10|G729_rand3|appraisal\endcsname{0.937}
\expandafter\def\csname cvlo@g2.TPR_calibrated|craw|payload10|G729_rand3|appraisal\endcsname{90.5}
\expandafter\def\csname cvhi@g2.TPR_calibrated|craw|payload10|G729_rand3|appraisal\endcsname{96.6}
\expandafter\def\csname cvn@g2.TPR_calibrated|craw|payload10|G729_rand3|appraisal\endcsname{281}
\expandafter\def\csname cvd@g2.TPR_calibrated|craw|payload10|G729_rand3|appraisal\endcsname{300}
\expandafter\def\csname cv@g2.TPR_calibrated|craw|payload10|G729|appraisal\endcsname{0}
\expandafter\def\csname cvlo@g2.TPR_calibrated|craw|payload10|G729|appraisal\endcsname{0.0}
\expandafter\def\csname cvhi@g2.TPR_calibrated|craw|payload10|G729|appraisal\endcsname{0.0}
\expandafter\def\csname cvn@g2.TPR_calibrated|craw|payload10|G729|appraisal\endcsname{0}
\expandafter\def\csname cvd@g2.TPR_calibrated|craw|payload10|G729|appraisal\endcsname{300}
\expandafter\def\csname cv@g2.TPR_calibrated|craw|payload10|NB475|appraisal\endcsname{0.753}
\expandafter\def\csname cvlo@g2.TPR_calibrated|craw|payload10|NB475|appraisal\endcsname{68.8}
\expandafter\def\csname cvhi@g2.TPR_calibrated|craw|payload10|NB475|appraisal\endcsname{81.6}
\expandafter\def\csname cvn@g2.TPR_calibrated|craw|payload10|NB475|appraisal\endcsname{226}
\expandafter\def\csname cvd@g2.TPR_calibrated|craw|payload10|NB475|appraisal\endcsname{300}
\expandafter\def\csname cv@g2.TPR_calibrated|craw|payload10|NB74|appraisal\endcsname{0.967}
\expandafter\def\csname cvlo@g2.TPR_calibrated|craw|payload10|NB74|appraisal\endcsname{94.0}
\expandafter\def\csname cvhi@g2.TPR_calibrated|craw|payload10|NB74|appraisal\endcsname{98.7}
\expandafter\def\csname cvn@g2.TPR_calibrated|craw|payload10|NB74|appraisal\endcsname{290}
\expandafter\def\csname cvd@g2.TPR_calibrated|craw|payload10|NB74|appraisal\endcsname{300}
\expandafter\def\csname cv@g2.TPR_calibrated|craw|payload10|OP24_rand3_fec|appraisal\endcsname{0}
\expandafter\def\csname cvlo@g2.TPR_calibrated|craw|payload10|OP24_rand3_fec|appraisal\endcsname{0.0}
\expandafter\def\csname cvhi@g2.TPR_calibrated|craw|payload10|OP24_rand3_fec|appraisal\endcsname{0.0}
\expandafter\def\csname cvn@g2.TPR_calibrated|craw|payload10|OP24_rand3_fec|appraisal\endcsname{0}
\expandafter\def\csname cvd@g2.TPR_calibrated|craw|payload10|OP24_rand3_fec|appraisal\endcsname{300}
\expandafter\def\csname cv@g2.TPR_calibrated|craw|payload10|P1_rand3|appraisal\endcsname{0}
\expandafter\def\csname cvlo@g2.TPR_calibrated|craw|payload10|P1_rand3|appraisal\endcsname{0.0}
\expandafter\def\csname cvhi@g2.TPR_calibrated|craw|payload10|P1_rand3|appraisal\endcsname{0.0}
\expandafter\def\csname cvn@g2.TPR_calibrated|craw|payload10|P1_rand3|appraisal\endcsname{0}
\expandafter\def\csname cvd@g2.TPR_calibrated|craw|payload10|P1_rand3|appraisal\endcsname{300}
\expandafter\def\csname cv@g2.TPR_calibrated|craw|payload10|P2_jbm5|appraisal\endcsname{0}
\expandafter\def\csname cvlo@g2.TPR_calibrated|craw|payload10|P2_jbm5|appraisal\endcsname{0.0}
\expandafter\def\csname cvhi@g2.TPR_calibrated|craw|payload10|P2_jbm5|appraisal\endcsname{0.0}
\expandafter\def\csname cvn@g2.TPR_calibrated|craw|payload10|P2_jbm5|appraisal\endcsname{0}
\expandafter\def\csname cvd@g2.TPR_calibrated|craw|payload10|P2_jbm5|appraisal\endcsname{300}
\expandafter\def\csname cv@g2.TPR_calibrated|craw|payload10|P3_rand3|appraisal\endcsname{0.99}
\expandafter\def\csname cvlo@g2.TPR_calibrated|craw|payload10|P3_rand3|appraisal\endcsname{97.7}
\expandafter\def\csname cvhi@g2.TPR_calibrated|craw|payload10|P3_rand3|appraisal\endcsname{100.0}
\expandafter\def\csname cvn@g2.TPR_calibrated|craw|payload10|P3_rand3|appraisal\endcsname{297}
\expandafter\def\csname cvd@g2.TPR_calibrated|craw|payload10|P3_rand3|appraisal\endcsname{300}
\expandafter\def\csname cv@g2.TPR_calibrated|craw|payload10|WB660|appraisal\endcsname{0.983}
\expandafter\def\csname cvlo@g2.TPR_calibrated|craw|payload10|WB660|appraisal\endcsname{96.7}
\expandafter\def\csname cvhi@g2.TPR_calibrated|craw|payload10|WB660|appraisal\endcsname{99.7}
\expandafter\def\csname cvn@g2.TPR_calibrated|craw|payload10|WB660|appraisal\endcsname{295}
\expandafter\def\csname cvd@g2.TPR_calibrated|craw|payload10|WB660|appraisal\endcsname{300}
\expandafter\def\csname cv@g2.TPR_calibrated|perth|presence|EVS_CA132|appraisal\endcsname{0.677}
\expandafter\def\csname cvlo@g2.TPR_calibrated|perth|presence|EVS_CA132|appraisal\endcsname{60.3}
\expandafter\def\csname cvhi@g2.TPR_calibrated|perth|presence|EVS_CA132|appraisal\endcsname{74.8}
\expandafter\def\csname cvn@g2.TPR_calibrated|perth|presence|EVS_CA132|appraisal\endcsname{203}
\expandafter\def\csname cvd@g2.TPR_calibrated|perth|presence|EVS_CA132|appraisal\endcsname{300}
\expandafter\def\csname cv@g2.TPR_calibrated|perth|presence|EVS_IO1265|appraisal\endcsname{0.907}
\expandafter\def\csname cvlo@g2.TPR_calibrated|perth|presence|EVS_IO1265|appraisal\endcsname{86.6}
\expandafter\def\csname cvhi@g2.TPR_calibrated|perth|presence|EVS_IO1265|appraisal\endcsname{94.4}
\expandafter\def\csname cvn@g2.TPR_calibrated|perth|presence|EVS_IO1265|appraisal\endcsname{272}
\expandafter\def\csname cvd@g2.TPR_calibrated|perth|presence|EVS_IO1265|appraisal\endcsname{300}
\expandafter\def\csname cv@g2.TPR_calibrated|perth|presence|EVS_SWB132|appraisal\endcsname{0.913}
\expandafter\def\csname cvlo@g2.TPR_calibrated|perth|presence|EVS_SWB132|appraisal\endcsname{87.6}
\expandafter\def\csname cvhi@g2.TPR_calibrated|perth|presence|EVS_SWB132|appraisal\endcsname{94.7}
\expandafter\def\csname cvn@g2.TPR_calibrated|perth|presence|EVS_SWB132|appraisal\endcsname{274}
\expandafter\def\csname cvd@g2.TPR_calibrated|perth|presence|EVS_SWB132|appraisal\endcsname{300}
\expandafter\def\csname cv@g2.TPR_calibrated|perth|presence|G729_rand3|appraisal\endcsname{0.337}
\expandafter\def\csname cvlo@g2.TPR_calibrated|perth|presence|G729_rand3|appraisal\endcsname{25.5}
\expandafter\def\csname cvhi@g2.TPR_calibrated|perth|presence|G729_rand3|appraisal\endcsname{41.8}
\expandafter\def\csname cvn@g2.TPR_calibrated|perth|presence|G729_rand3|appraisal\endcsname{101}
\expandafter\def\csname cvd@g2.TPR_calibrated|perth|presence|G729_rand3|appraisal\endcsname{300}
\expandafter\def\csname cv@g2.TPR_calibrated|perth|presence|G729|appraisal\endcsname{0.43}
\expandafter\def\csname cvlo@g2.TPR_calibrated|perth|presence|G729|appraisal\endcsname{33.8}
\expandafter\def\csname cvhi@g2.TPR_calibrated|perth|presence|G729|appraisal\endcsname{52.3}
\expandafter\def\csname cvn@g2.TPR_calibrated|perth|presence|G729|appraisal\endcsname{129}
\expandafter\def\csname cvd@g2.TPR_calibrated|perth|presence|G729|appraisal\endcsname{300}
\expandafter\def\csname cv@g2.TPR_calibrated|perth|presence|NB475|appraisal\endcsname{0.22}
\expandafter\def\csname cvlo@g2.TPR_calibrated|perth|presence|NB475|appraisal\endcsname{14.9}
\expandafter\def\csname cvhi@g2.TPR_calibrated|perth|presence|NB475|appraisal\endcsname{29.1}
\expandafter\def\csname cvn@g2.TPR_calibrated|perth|presence|NB475|appraisal\endcsname{66}
\expandafter\def\csname cvd@g2.TPR_calibrated|perth|presence|NB475|appraisal\endcsname{300}
\expandafter\def\csname cv@g2.TPR_calibrated|perth|presence|NB74|appraisal\endcsname{0.493}
\expandafter\def\csname cvlo@g2.TPR_calibrated|perth|presence|NB74|appraisal\endcsname{39.9}
\expandafter\def\csname cvhi@g2.TPR_calibrated|perth|presence|NB74|appraisal\endcsname{58.2}
\expandafter\def\csname cvn@g2.TPR_calibrated|perth|presence|NB74|appraisal\endcsname{148}
\expandafter\def\csname cvd@g2.TPR_calibrated|perth|presence|NB74|appraisal\endcsname{300}
\expandafter\def\csname cv@g2.TPR_calibrated|perth|presence|OP24_rand3_fec|appraisal\endcsname{0.963}
\expandafter\def\csname cvlo@g2.TPR_calibrated|perth|presence|OP24_rand3_fec|appraisal\endcsname{93.4}
\expandafter\def\csname cvhi@g2.TPR_calibrated|perth|presence|OP24_rand3_fec|appraisal\endcsname{98.7}
\expandafter\def\csname cvn@g2.TPR_calibrated|perth|presence|OP24_rand3_fec|appraisal\endcsname{289}
\expandafter\def\csname cvd@g2.TPR_calibrated|perth|presence|OP24_rand3_fec|appraisal\endcsname{300}
\expandafter\def\csname cv@g2.TPR_calibrated|perth|presence|P1_rand3|appraisal\endcsname{0.847}
\expandafter\def\csname cvlo@g2.TPR_calibrated|perth|presence|P1_rand3|appraisal\endcsname{79.2}
\expandafter\def\csname cvhi@g2.TPR_calibrated|perth|presence|P1_rand3|appraisal\endcsname{90.0}
\expandafter\def\csname cvn@g2.TPR_calibrated|perth|presence|P1_rand3|appraisal\endcsname{254}
\expandafter\def\csname cvd@g2.TPR_calibrated|perth|presence|P1_rand3|appraisal\endcsname{300}
\expandafter\def\csname cv@g2.TPR_calibrated|perth|presence|P2_jbm5|appraisal\endcsname{0.84}
\expandafter\def\csname cvlo@g2.TPR_calibrated|perth|presence|P2_jbm5|appraisal\endcsname{78.9}
\expandafter\def\csname cvhi@g2.TPR_calibrated|perth|presence|P2_jbm5|appraisal\endcsname{88.8}
\expandafter\def\csname cvn@g2.TPR_calibrated|perth|presence|P2_jbm5|appraisal\endcsname{252}
\expandafter\def\csname cvd@g2.TPR_calibrated|perth|presence|P2_jbm5|appraisal\endcsname{300}
\expandafter\def\csname cv@g2.TPR_calibrated|perth|presence|P3_rand3|appraisal\endcsname{0.72}
\expandafter\def\csname cvlo@g2.TPR_calibrated|perth|presence|P3_rand3|appraisal\endcsname{64.3}
\expandafter\def\csname cvhi@g2.TPR_calibrated|perth|presence|P3_rand3|appraisal\endcsname{79.2}
\expandafter\def\csname cvn@g2.TPR_calibrated|perth|presence|P3_rand3|appraisal\endcsname{216}
\expandafter\def\csname cvd@g2.TPR_calibrated|perth|presence|P3_rand3|appraisal\endcsname{300}
\expandafter\def\csname cv@g2.TPR_calibrated|perth|presence|WB660|appraisal\endcsname{0.407}
\expandafter\def\csname cvlo@g2.TPR_calibrated|perth|presence|WB660|appraisal\endcsname{32.8}
\expandafter\def\csname cvhi@g2.TPR_calibrated|perth|presence|WB660|appraisal\endcsname{48.4}
\expandafter\def\csname cvn@g2.TPR_calibrated|perth|presence|WB660|appraisal\endcsname{122}
\expandafter\def\csname cvd@g2.TPR_calibrated|perth|presence|WB660|appraisal\endcsname{300}
\expandafter\def\csname cv@g2.TPR_default|audioseal_base_a0.5|AP_g722_WB1265|appraisal\endcsname{0}
\expandafter\def\csname cvlo@g2.TPR_default|audioseal_base_a0.5|AP_g722_WB1265|appraisal\endcsname{0.0}
\expandafter\def\csname cvhi@g2.TPR_default|audioseal_base_a0.5|AP_g722_WB1265|appraisal\endcsname{0.0}
\expandafter\def\csname cvn@g2.TPR_default|audioseal_base_a0.5|AP_g722_WB1265|appraisal\endcsname{0}
\expandafter\def\csname cvd@g2.TPR_default|audioseal_base_a0.5|AP_g722_WB1265|appraisal\endcsname{300}
\expandafter\def\csname cv@g2.TPR_default|audioseal_base_a0.5|AP_opus16|appraisal\endcsname{0}
\expandafter\def\csname cvlo@g2.TPR_default|audioseal_base_a0.5|AP_opus16|appraisal\endcsname{0.0}
\expandafter\def\csname cvhi@g2.TPR_default|audioseal_base_a0.5|AP_opus16|appraisal\endcsname{0.0}
\expandafter\def\csname cvn@g2.TPR_default|audioseal_base_a0.5|AP_opus16|appraisal\endcsname{0}
\expandafter\def\csname cvd@g2.TPR_default|audioseal_base_a0.5|AP_opus16|appraisal\endcsname{300}
\expandafter\def\csname cv@g2.TPR_default|audioseal_base_a0.5|AP_ulaw_G729|appraisal\endcsname{0}
\expandafter\def\csname cvlo@g2.TPR_default|audioseal_base_a0.5|AP_ulaw_G729|appraisal\endcsname{0.0}
\expandafter\def\csname cvhi@g2.TPR_default|audioseal_base_a0.5|AP_ulaw_G729|appraisal\endcsname{0.0}
\expandafter\def\csname cvn@g2.TPR_default|audioseal_base_a0.5|AP_ulaw_G729|appraisal\endcsname{0}
\expandafter\def\csname cvd@g2.TPR_default|audioseal_base_a0.5|AP_ulaw_G729|appraisal\endcsname{300}
\expandafter\def\csname cv@g2.TPR_default|audioseal_base_a0.5|AP_ulaw_NB122|appraisal\endcsname{0}
\expandafter\def\csname cvlo@g2.TPR_default|audioseal_base_a0.5|AP_ulaw_NB122|appraisal\endcsname{0.0}
\expandafter\def\csname cvhi@g2.TPR_default|audioseal_base_a0.5|AP_ulaw_NB122|appraisal\endcsname{0.0}
\expandafter\def\csname cvn@g2.TPR_default|audioseal_base_a0.5|AP_ulaw_NB122|appraisal\endcsname{0}
\expandafter\def\csname cvd@g2.TPR_default|audioseal_base_a0.5|AP_ulaw_NB122|appraisal\endcsname{300}
\expandafter\def\csname cv@g2.TPR_default|audioseal_base_a0.5|AP_ulaw_WB1265|appraisal\endcsname{0}
\expandafter\def\csname cvlo@g2.TPR_default|audioseal_base_a0.5|AP_ulaw_WB1265|appraisal\endcsname{0.0}
\expandafter\def\csname cvhi@g2.TPR_default|audioseal_base_a0.5|AP_ulaw_WB1265|appraisal\endcsname{0.0}
\expandafter\def\csname cvn@g2.TPR_default|audioseal_base_a0.5|AP_ulaw_WB1265|appraisal\endcsname{0}
\expandafter\def\csname cvd@g2.TPR_default|audioseal_base_a0.5|AP_ulaw_WB1265|appraisal\endcsname{300}
\expandafter\def\csname cv@g2.TPR_default|audioseal_base_a0.5|CA_jbm10|appraisal\endcsname{0}
\expandafter\def\csname cvlo@g2.TPR_default|audioseal_base_a0.5|CA_jbm10|appraisal\endcsname{0.0}
\expandafter\def\csname cvhi@g2.TPR_default|audioseal_base_a0.5|CA_jbm10|appraisal\endcsname{0.0}
\expandafter\def\csname cvn@g2.TPR_default|audioseal_base_a0.5|CA_jbm10|appraisal\endcsname{0}
\expandafter\def\csname cvd@g2.TPR_default|audioseal_base_a0.5|CA_jbm10|appraisal\endcsname{300}
\expandafter\def\csname cv@g2.TPR_default|audioseal_base_a0.5|CA_jbm5|appraisal\endcsname{0.0033}
\expandafter\def\csname cvlo@g2.TPR_default|audioseal_base_a0.5|CA_jbm5|appraisal\endcsname{0.0}
\expandafter\def\csname cvhi@g2.TPR_default|audioseal_base_a0.5|CA_jbm5|appraisal\endcsname{1.0}
\expandafter\def\csname cvn@g2.TPR_default|audioseal_base_a0.5|CA_jbm5|appraisal\endcsname{1}
\expandafter\def\csname cvd@g2.TPR_default|audioseal_base_a0.5|CA_jbm5|appraisal\endcsname{300}
\expandafter\def\csname cv@g2.TPR_default|audioseal_base_a0.5|EVS_CA132|appraisal\endcsname{0}
\expandafter\def\csname cvlo@g2.TPR_default|audioseal_base_a0.5|EVS_CA132|appraisal\endcsname{0.0}
\expandafter\def\csname cvhi@g2.TPR_default|audioseal_base_a0.5|EVS_CA132|appraisal\endcsname{0.0}
\expandafter\def\csname cvn@g2.TPR_default|audioseal_base_a0.5|EVS_CA132|appraisal\endcsname{0}
\expandafter\def\csname cvd@g2.TPR_default|audioseal_base_a0.5|EVS_CA132|appraisal\endcsname{300}
\expandafter\def\csname cv@g2.TPR_default|audioseal_base_a0.5|EVS_IO1265|appraisal\endcsname{0.0033}
\expandafter\def\csname cvlo@g2.TPR_default|audioseal_base_a0.5|EVS_IO1265|appraisal\endcsname{0.0}
\expandafter\def\csname cvhi@g2.TPR_default|audioseal_base_a0.5|EVS_IO1265|appraisal\endcsname{1.0}
\expandafter\def\csname cvn@g2.TPR_default|audioseal_base_a0.5|EVS_IO1265|appraisal\endcsname{1}
\expandafter\def\csname cvd@g2.TPR_default|audioseal_base_a0.5|EVS_IO1265|appraisal\endcsname{300}
\expandafter\def\csname cv@g2.TPR_default|audioseal_base_a0.5|EVS_SWB132|appraisal\endcsname{0}
\expandafter\def\csname cvlo@g2.TPR_default|audioseal_base_a0.5|EVS_SWB132|appraisal\endcsname{0.0}
\expandafter\def\csname cvhi@g2.TPR_default|audioseal_base_a0.5|EVS_SWB132|appraisal\endcsname{0.0}
\expandafter\def\csname cvn@g2.TPR_default|audioseal_base_a0.5|EVS_SWB132|appraisal\endcsname{0}
\expandafter\def\csname cvd@g2.TPR_default|audioseal_base_a0.5|EVS_SWB132|appraisal\endcsname{300}
\expandafter\def\csname cv@g2.TPR_default|audioseal_base_a0.5|EVS_SWB244|appraisal\endcsname{0.253}
\expandafter\def\csname cvlo@g2.TPR_default|audioseal_base_a0.5|EVS_SWB244|appraisal\endcsname{20.0}
\expandafter\def\csname cvhi@g2.TPR_default|audioseal_base_a0.5|EVS_SWB244|appraisal\endcsname{31.0}
\expandafter\def\csname cvn@g2.TPR_default|audioseal_base_a0.5|EVS_SWB244|appraisal\endcsname{76}
\expandafter\def\csname cvd@g2.TPR_default|audioseal_base_a0.5|EVS_SWB244|appraisal\endcsname{300}
\expandafter\def\csname cv@g2.TPR_default|audioseal_base_a0.5|G729_gil3|appraisal\endcsname{0}
\expandafter\def\csname cvlo@g2.TPR_default|audioseal_base_a0.5|G729_gil3|appraisal\endcsname{0.0}
\expandafter\def\csname cvhi@g2.TPR_default|audioseal_base_a0.5|G729_gil3|appraisal\endcsname{0.0}
\expandafter\def\csname cvn@g2.TPR_default|audioseal_base_a0.5|G729_gil3|appraisal\endcsname{0}
\expandafter\def\csname cvd@g2.TPR_default|audioseal_base_a0.5|G729_gil3|appraisal\endcsname{300}
\expandafter\def\csname cv@g2.TPR_default|audioseal_base_a0.5|G729_rand3|appraisal\endcsname{0}
\expandafter\def\csname cvlo@g2.TPR_default|audioseal_base_a0.5|G729_rand3|appraisal\endcsname{0.0}
\expandafter\def\csname cvhi@g2.TPR_default|audioseal_base_a0.5|G729_rand3|appraisal\endcsname{0.0}
\expandafter\def\csname cvn@g2.TPR_default|audioseal_base_a0.5|G729_rand3|appraisal\endcsname{0}
\expandafter\def\csname cvd@g2.TPR_default|audioseal_base_a0.5|G729_rand3|appraisal\endcsname{300}
\expandafter\def\csname cv@g2.TPR_default|audioseal_base_a0.5|G729|appraisal\endcsname{0}
\expandafter\def\csname cvlo@g2.TPR_default|audioseal_base_a0.5|G729|appraisal\endcsname{0.0}
\expandafter\def\csname cvhi@g2.TPR_default|audioseal_base_a0.5|G729|appraisal\endcsname{0.0}
\expandafter\def\csname cvn@g2.TPR_default|audioseal_base_a0.5|G729|appraisal\endcsname{0}
\expandafter\def\csname cvd@g2.TPR_default|audioseal_base_a0.5|G729|appraisal\endcsname{300}
\expandafter\def\csname cv@g2.TPR_default|audioseal_base_a0.5|NB475|appraisal\endcsname{0}
\expandafter\def\csname cvlo@g2.TPR_default|audioseal_base_a0.5|NB475|appraisal\endcsname{0.0}
\expandafter\def\csname cvhi@g2.TPR_default|audioseal_base_a0.5|NB475|appraisal\endcsname{0.0}
\expandafter\def\csname cvn@g2.TPR_default|audioseal_base_a0.5|NB475|appraisal\endcsname{0}
\expandafter\def\csname cvd@g2.TPR_default|audioseal_base_a0.5|NB475|appraisal\endcsname{300}
\expandafter\def\csname cv@g2.TPR_default|audioseal_base_a0.5|NB59|appraisal\endcsname{0}
\expandafter\def\csname cvlo@g2.TPR_default|audioseal_base_a0.5|NB59|appraisal\endcsname{0.0}
\expandafter\def\csname cvhi@g2.TPR_default|audioseal_base_a0.5|NB59|appraisal\endcsname{0.0}
\expandafter\def\csname cvn@g2.TPR_default|audioseal_base_a0.5|NB59|appraisal\endcsname{0}
\expandafter\def\csname cvd@g2.TPR_default|audioseal_base_a0.5|NB59|appraisal\endcsname{300}
\expandafter\def\csname cv@g2.TPR_default|audioseal_base_a0.5|NB74|appraisal\endcsname{0}
\expandafter\def\csname cvlo@g2.TPR_default|audioseal_base_a0.5|NB74|appraisal\endcsname{0.0}
\expandafter\def\csname cvhi@g2.TPR_default|audioseal_base_a0.5|NB74|appraisal\endcsname{0.0}
\expandafter\def\csname cvn@g2.TPR_default|audioseal_base_a0.5|NB74|appraisal\endcsname{0}
\expandafter\def\csname cvd@g2.TPR_default|audioseal_base_a0.5|NB74|appraisal\endcsname{300}
\expandafter\def\csname cv@g2.TPR_default|audioseal_base_a0.5|OP24_rand3_fec|appraisal\endcsname{0}
\expandafter\def\csname cvlo@g2.TPR_default|audioseal_base_a0.5|OP24_rand3_fec|appraisal\endcsname{0.0}
\expandafter\def\csname cvhi@g2.TPR_default|audioseal_base_a0.5|OP24_rand3_fec|appraisal\endcsname{0.0}
\expandafter\def\csname cvn@g2.TPR_default|audioseal_base_a0.5|OP24_rand3_fec|appraisal\endcsname{0}
\expandafter\def\csname cvd@g2.TPR_default|audioseal_base_a0.5|OP24_rand3_fec|appraisal\endcsname{300}
\expandafter\def\csname cv@g2.TPR_default|audioseal_base_a0.5|OP24_rand3|appraisal\endcsname{0.0033}
\expandafter\def\csname cvlo@g2.TPR_default|audioseal_base_a0.5|OP24_rand3|appraisal\endcsname{0.0}
\expandafter\def\csname cvhi@g2.TPR_default|audioseal_base_a0.5|OP24_rand3|appraisal\endcsname{1.0}
\expandafter\def\csname cvn@g2.TPR_default|audioseal_base_a0.5|OP24_rand3|appraisal\endcsname{1}
\expandafter\def\csname cvd@g2.TPR_default|audioseal_base_a0.5|OP24_rand3|appraisal\endcsname{300}
\expandafter\def\csname cv@g2.TPR_default|audioseal_base_a0.5|OP24|appraisal\endcsname{0.0033}
\expandafter\def\csname cvlo@g2.TPR_default|audioseal_base_a0.5|OP24|appraisal\endcsname{0.0}
\expandafter\def\csname cvhi@g2.TPR_default|audioseal_base_a0.5|OP24|appraisal\endcsname{1.0}
\expandafter\def\csname cvn@g2.TPR_default|audioseal_base_a0.5|OP24|appraisal\endcsname{1}
\expandafter\def\csname cvd@g2.TPR_default|audioseal_base_a0.5|OP24|appraisal\endcsname{300}
\expandafter\def\csname cv@g2.TPR_default|audioseal_base_a0.5|P1_gil3|appraisal\endcsname{0}
\expandafter\def\csname cvlo@g2.TPR_default|audioseal_base_a0.5|P1_gil3|appraisal\endcsname{0.0}
\expandafter\def\csname cvhi@g2.TPR_default|audioseal_base_a0.5|P1_gil3|appraisal\endcsname{0.0}
\expandafter\def\csname cvn@g2.TPR_default|audioseal_base_a0.5|P1_gil3|appraisal\endcsname{0}
\expandafter\def\csname cvd@g2.TPR_default|audioseal_base_a0.5|P1_gil3|appraisal\endcsname{300}
\expandafter\def\csname cv@g2.TPR_default|audioseal_base_a0.5|P1_rand3|appraisal\endcsname{0}
\expandafter\def\csname cvlo@g2.TPR_default|audioseal_base_a0.5|P1_rand3|appraisal\endcsname{0.0}
\expandafter\def\csname cvhi@g2.TPR_default|audioseal_base_a0.5|P1_rand3|appraisal\endcsname{0.0}
\expandafter\def\csname cvn@g2.TPR_default|audioseal_base_a0.5|P1_rand3|appraisal\endcsname{0}
\expandafter\def\csname cvd@g2.TPR_default|audioseal_base_a0.5|P1_rand3|appraisal\endcsname{300}
\expandafter\def\csname cv@g2.TPR_default|audioseal_base_a0.5|P2_jbm10|appraisal\endcsname{0.0033}
\expandafter\def\csname cvlo@g2.TPR_default|audioseal_base_a0.5|P2_jbm10|appraisal\endcsname{0.0}
\expandafter\def\csname cvhi@g2.TPR_default|audioseal_base_a0.5|P2_jbm10|appraisal\endcsname{1.0}
\expandafter\def\csname cvn@g2.TPR_default|audioseal_base_a0.5|P2_jbm10|appraisal\endcsname{1}
\expandafter\def\csname cvd@g2.TPR_default|audioseal_base_a0.5|P2_jbm10|appraisal\endcsname{300}
\expandafter\def\csname cv@g2.TPR_default|audioseal_base_a0.5|P2_jbm5|appraisal\endcsname{0.0033}
\expandafter\def\csname cvlo@g2.TPR_default|audioseal_base_a0.5|P2_jbm5|appraisal\endcsname{0.0}
\expandafter\def\csname cvhi@g2.TPR_default|audioseal_base_a0.5|P2_jbm5|appraisal\endcsname{1.0}
\expandafter\def\csname cvn@g2.TPR_default|audioseal_base_a0.5|P2_jbm5|appraisal\endcsname{1}
\expandafter\def\csname cvd@g2.TPR_default|audioseal_base_a0.5|P2_jbm5|appraisal\endcsname{300}
\expandafter\def\csname cv@g2.TPR_default|audioseal_base_a0.5|P3_gil3|appraisal\endcsname{0}
\expandafter\def\csname cvlo@g2.TPR_default|audioseal_base_a0.5|P3_gil3|appraisal\endcsname{0.0}
\expandafter\def\csname cvhi@g2.TPR_default|audioseal_base_a0.5|P3_gil3|appraisal\endcsname{0.0}
\expandafter\def\csname cvn@g2.TPR_default|audioseal_base_a0.5|P3_gil3|appraisal\endcsname{0}
\expandafter\def\csname cvd@g2.TPR_default|audioseal_base_a0.5|P3_gil3|appraisal\endcsname{300}
\expandafter\def\csname cv@g2.TPR_default|audioseal_base_a0.5|P3_rand3|appraisal\endcsname{0}
\expandafter\def\csname cvlo@g2.TPR_default|audioseal_base_a0.5|P3_rand3|appraisal\endcsname{0.0}
\expandafter\def\csname cvhi@g2.TPR_default|audioseal_base_a0.5|P3_rand3|appraisal\endcsname{0.0}
\expandafter\def\csname cvn@g2.TPR_default|audioseal_base_a0.5|P3_rand3|appraisal\endcsname{0}
\expandafter\def\csname cvd@g2.TPR_default|audioseal_base_a0.5|P3_rand3|appraisal\endcsname{300}
\expandafter\def\csname cv@g2.TPR_default|audioseal_base_a0.5|WB660|appraisal\endcsname{0}
\expandafter\def\csname cvlo@g2.TPR_default|audioseal_base_a0.5|WB660|appraisal\endcsname{0.0}
\expandafter\def\csname cvhi@g2.TPR_default|audioseal_base_a0.5|WB660|appraisal\endcsname{0.0}
\expandafter\def\csname cvn@g2.TPR_default|audioseal_base_a0.5|WB660|appraisal\endcsname{0}
\expandafter\def\csname cvd@g2.TPR_default|audioseal_base_a0.5|WB660|appraisal\endcsname{300}
\expandafter\def\csname cv@g2.TPR_default|audioseal_base_a0.5|WB885|appraisal\endcsname{0}
\expandafter\def\csname cvlo@g2.TPR_default|audioseal_base_a0.5|WB885|appraisal\endcsname{0.0}
\expandafter\def\csname cvhi@g2.TPR_default|audioseal_base_a0.5|WB885|appraisal\endcsname{0.0}
\expandafter\def\csname cvn@g2.TPR_default|audioseal_base_a0.5|WB885|appraisal\endcsname{0}
\expandafter\def\csname cvd@g2.TPR_default|audioseal_base_a0.5|WB885|appraisal\endcsname{300}
\expandafter\def\csname cv@g2.TPR_default|audioseal_base|AP_g722_WB1265|appraisal\endcsname{0.117}
\expandafter\def\csname cvlo@g2.TPR_default|audioseal_base|AP_g722_WB1265|appraisal\endcsname{7.9}
\expandafter\def\csname cvhi@g2.TPR_default|audioseal_base|AP_g722_WB1265|appraisal\endcsname{15.8}
\expandafter\def\csname cvn@g2.TPR_default|audioseal_base|AP_g722_WB1265|appraisal\endcsname{35}
\expandafter\def\csname cvd@g2.TPR_default|audioseal_base|AP_g722_WB1265|appraisal\endcsname{300}
\expandafter\def\csname cv@g2.TPR_default|audioseal_base|AP_opus16|appraisal\endcsname{0.34}
\expandafter\def\csname cvlo@g2.TPR_default|audioseal_base|AP_opus16|appraisal\endcsname{28.6}
\expandafter\def\csname cvhi@g2.TPR_default|audioseal_base|AP_opus16|appraisal\endcsname{39.5}
\expandafter\def\csname cvn@g2.TPR_default|audioseal_base|AP_opus16|appraisal\endcsname{102}
\expandafter\def\csname cvd@g2.TPR_default|audioseal_base|AP_opus16|appraisal\endcsname{300}
\expandafter\def\csname cv@g2.TPR_default|audioseal_base|AP_ulaw_G729|appraisal\endcsname{0}
\expandafter\def\csname cvlo@g2.TPR_default|audioseal_base|AP_ulaw_G729|appraisal\endcsname{0.0}
\expandafter\def\csname cvhi@g2.TPR_default|audioseal_base|AP_ulaw_G729|appraisal\endcsname{0.0}
\expandafter\def\csname cvn@g2.TPR_default|audioseal_base|AP_ulaw_G729|appraisal\endcsname{0}
\expandafter\def\csname cvd@g2.TPR_default|audioseal_base|AP_ulaw_G729|appraisal\endcsname{300}
\expandafter\def\csname cv@g2.TPR_default|audioseal_base|AP_ulaw_NB122|appraisal\endcsname{0.0567}
\expandafter\def\csname cvlo@g2.TPR_default|audioseal_base|AP_ulaw_NB122|appraisal\endcsname{3.0}
\expandafter\def\csname cvhi@g2.TPR_default|audioseal_base|AP_ulaw_NB122|appraisal\endcsname{8.7}
\expandafter\def\csname cvn@g2.TPR_default|audioseal_base|AP_ulaw_NB122|appraisal\endcsname{17}
\expandafter\def\csname cvd@g2.TPR_default|audioseal_base|AP_ulaw_NB122|appraisal\endcsname{300}
\expandafter\def\csname cv@g2.TPR_default|audioseal_base|AP_ulaw_WB1265|appraisal\endcsname{0.0267}
\expandafter\def\csname cvlo@g2.TPR_default|audioseal_base|AP_ulaw_WB1265|appraisal\endcsname{0.7}
\expandafter\def\csname cvhi@g2.TPR_default|audioseal_base|AP_ulaw_WB1265|appraisal\endcsname{5.0}
\expandafter\def\csname cvn@g2.TPR_default|audioseal_base|AP_ulaw_WB1265|appraisal\endcsname{8}
\expandafter\def\csname cvd@g2.TPR_default|audioseal_base|AP_ulaw_WB1265|appraisal\endcsname{300}
\expandafter\def\csname cv@g2.TPR_default|audioseal_base|CA_jbm10|appraisal\endcsname{0.0833}
\expandafter\def\csname cvlo@g2.TPR_default|audioseal_base|CA_jbm10|appraisal\endcsname{4.9}
\expandafter\def\csname cvhi@g2.TPR_default|audioseal_base|CA_jbm10|appraisal\endcsname{12.2}
\expandafter\def\csname cvn@g2.TPR_default|audioseal_base|CA_jbm10|appraisal\endcsname{25}
\expandafter\def\csname cvd@g2.TPR_default|audioseal_base|CA_jbm10|appraisal\endcsname{300}
\expandafter\def\csname cv@g2.TPR_default|audioseal_base|CA_jbm5|appraisal\endcsname{0.08}
\expandafter\def\csname cvlo@g2.TPR_default|audioseal_base|CA_jbm5|appraisal\endcsname{5.0}
\expandafter\def\csname cvhi@g2.TPR_default|audioseal_base|CA_jbm5|appraisal\endcsname{11.1}
\expandafter\def\csname cvn@g2.TPR_default|audioseal_base|CA_jbm5|appraisal\endcsname{24}
\expandafter\def\csname cvd@g2.TPR_default|audioseal_base|CA_jbm5|appraisal\endcsname{300}
\expandafter\def\csname cv@g2.TPR_default|audioseal_base|EVS_CA132|appraisal\endcsname{0.203}
\expandafter\def\csname cvlo@g2.TPR_default|audioseal_base|EVS_CA132|appraisal\endcsname{15.2}
\expandafter\def\csname cvhi@g2.TPR_default|audioseal_base|EVS_CA132|appraisal\endcsname{25.7}
\expandafter\def\csname cvn@g2.TPR_default|audioseal_base|EVS_CA132|appraisal\endcsname{61}
\expandafter\def\csname cvd@g2.TPR_default|audioseal_base|EVS_CA132|appraisal\endcsname{300}
\expandafter\def\csname cv@g2.TPR_default|audioseal_base|EVS_IO1265|appraisal\endcsname{0.77}
\expandafter\def\csname cvlo@g2.TPR_default|audioseal_base|EVS_IO1265|appraisal\endcsname{70.9}
\expandafter\def\csname cvhi@g2.TPR_default|audioseal_base|EVS_IO1265|appraisal\endcsname{82.7}
\expandafter\def\csname cvn@g2.TPR_default|audioseal_base|EVS_IO1265|appraisal\endcsname{231}
\expandafter\def\csname cvd@g2.TPR_default|audioseal_base|EVS_IO1265|appraisal\endcsname{300}
\expandafter\def\csname cv@g2.TPR_default|audioseal_base|EVS_SWB132|appraisal\endcsname{0.38}
\expandafter\def\csname cvlo@g2.TPR_default|audioseal_base|EVS_SWB132|appraisal\endcsname{31.0}
\expandafter\def\csname cvhi@g2.TPR_default|audioseal_base|EVS_SWB132|appraisal\endcsname{44.9}
\expandafter\def\csname cvn@g2.TPR_default|audioseal_base|EVS_SWB132|appraisal\endcsname{114}
\expandafter\def\csname cvd@g2.TPR_default|audioseal_base|EVS_SWB132|appraisal\endcsname{300}
\expandafter\def\csname cv@g2.TPR_default|audioseal_base|EVS_SWB244|appraisal\endcsname{0.997}
\expandafter\def\csname cvlo@g2.TPR_default|audioseal_base|EVS_SWB244|appraisal\endcsname{99.0}
\expandafter\def\csname cvhi@g2.TPR_default|audioseal_base|EVS_SWB244|appraisal\endcsname{100.0}
\expandafter\def\csname cvn@g2.TPR_default|audioseal_base|EVS_SWB244|appraisal\endcsname{299}
\expandafter\def\csname cvd@g2.TPR_default|audioseal_base|EVS_SWB244|appraisal\endcsname{300}
\expandafter\def\csname cv@g2.TPR_default|audioseal_base|G729_gil3|appraisal\endcsname{0}
\expandafter\def\csname cvlo@g2.TPR_default|audioseal_base|G729_gil3|appraisal\endcsname{0.0}
\expandafter\def\csname cvhi@g2.TPR_default|audioseal_base|G729_gil3|appraisal\endcsname{0.0}
\expandafter\def\csname cvn@g2.TPR_default|audioseal_base|G729_gil3|appraisal\endcsname{0}
\expandafter\def\csname cvd@g2.TPR_default|audioseal_base|G729_gil3|appraisal\endcsname{300}
\expandafter\def\csname cv@g2.TPR_default|audioseal_base|G729_rand3|appraisal\endcsname{0}
\expandafter\def\csname cvlo@g2.TPR_default|audioseal_base|G729_rand3|appraisal\endcsname{0.0}
\expandafter\def\csname cvhi@g2.TPR_default|audioseal_base|G729_rand3|appraisal\endcsname{0.0}
\expandafter\def\csname cvn@g2.TPR_default|audioseal_base|G729_rand3|appraisal\endcsname{0}
\expandafter\def\csname cvd@g2.TPR_default|audioseal_base|G729_rand3|appraisal\endcsname{300}
\expandafter\def\csname cv@g2.TPR_default|audioseal_base|G729|appraisal\endcsname{0}
\expandafter\def\csname cvlo@g2.TPR_default|audioseal_base|G729|appraisal\endcsname{0.0}
\expandafter\def\csname cvhi@g2.TPR_default|audioseal_base|G729|appraisal\endcsname{0.0}
\expandafter\def\csname cvn@g2.TPR_default|audioseal_base|G729|appraisal\endcsname{0}
\expandafter\def\csname cvd@g2.TPR_default|audioseal_base|G729|appraisal\endcsname{300}
\expandafter\def\csname cv@g2.TPR_default|audioseal_base|NB475|appraisal\endcsname{0}
\expandafter\def\csname cvlo@g2.TPR_default|audioseal_base|NB475|appraisal\endcsname{0.0}
\expandafter\def\csname cvhi@g2.TPR_default|audioseal_base|NB475|appraisal\endcsname{0.0}
\expandafter\def\csname cvn@g2.TPR_default|audioseal_base|NB475|appraisal\endcsname{0}
\expandafter\def\csname cvd@g2.TPR_default|audioseal_base|NB475|appraisal\endcsname{300}
\expandafter\def\csname cv@g2.TPR_default|audioseal_base|NB59|appraisal\endcsname{0}
\expandafter\def\csname cvlo@g2.TPR_default|audioseal_base|NB59|appraisal\endcsname{0.0}
\expandafter\def\csname cvhi@g2.TPR_default|audioseal_base|NB59|appraisal\endcsname{0.0}
\expandafter\def\csname cvn@g2.TPR_default|audioseal_base|NB59|appraisal\endcsname{0}
\expandafter\def\csname cvd@g2.TPR_default|audioseal_base|NB59|appraisal\endcsname{300}
\expandafter\def\csname cv@g2.TPR_default|audioseal_base|NB74|appraisal\endcsname{0}
\expandafter\def\csname cvlo@g2.TPR_default|audioseal_base|NB74|appraisal\endcsname{0.0}
\expandafter\def\csname cvhi@g2.TPR_default|audioseal_base|NB74|appraisal\endcsname{0.0}
\expandafter\def\csname cvn@g2.TPR_default|audioseal_base|NB74|appraisal\endcsname{0}
\expandafter\def\csname cvd@g2.TPR_default|audioseal_base|NB74|appraisal\endcsname{300}
\expandafter\def\csname cv@g2.TPR_default|audioseal_base|OP24_rand3_fec|appraisal\endcsname{0.433}
\expandafter\def\csname cvlo@g2.TPR_default|audioseal_base|OP24_rand3_fec|appraisal\endcsname{38.2}
\expandafter\def\csname cvhi@g2.TPR_default|audioseal_base|OP24_rand3_fec|appraisal\endcsname{48.8}
\expandafter\def\csname cvn@g2.TPR_default|audioseal_base|OP24_rand3_fec|appraisal\endcsname{130}
\expandafter\def\csname cvd@g2.TPR_default|audioseal_base|OP24_rand3_fec|appraisal\endcsname{300}
\expandafter\def\csname cv@g2.TPR_default|audioseal_base|OP24_rand3|appraisal\endcsname{0.567}
\expandafter\def\csname cvlo@g2.TPR_default|audioseal_base|OP24_rand3|appraisal\endcsname{51.5}
\expandafter\def\csname cvhi@g2.TPR_default|audioseal_base|OP24_rand3|appraisal\endcsname{62.1}
\expandafter\def\csname cvn@g2.TPR_default|audioseal_base|OP24_rand3|appraisal\endcsname{170}
\expandafter\def\csname cvd@g2.TPR_default|audioseal_base|OP24_rand3|appraisal\endcsname{300}
\expandafter\def\csname cv@g2.TPR_default|audioseal_base|OP24|appraisal\endcsname{0.603}
\expandafter\def\csname cvlo@g2.TPR_default|audioseal_base|OP24|appraisal\endcsname{55.5}
\expandafter\def\csname cvhi@g2.TPR_default|audioseal_base|OP24|appraisal\endcsname{65.7}
\expandafter\def\csname cvn@g2.TPR_default|audioseal_base|OP24|appraisal\endcsname{181}
\expandafter\def\csname cvd@g2.TPR_default|audioseal_base|OP24|appraisal\endcsname{300}
\expandafter\def\csname cv@g2.TPR_default|audioseal_base|P1_gil3|appraisal\endcsname{0.0233}
\expandafter\def\csname cvlo@g2.TPR_default|audioseal_base|P1_gil3|appraisal\endcsname{1.0}
\expandafter\def\csname cvhi@g2.TPR_default|audioseal_base|P1_gil3|appraisal\endcsname{4.0}
\expandafter\def\csname cvn@g2.TPR_default|audioseal_base|P1_gil3|appraisal\endcsname{7}
\expandafter\def\csname cvd@g2.TPR_default|audioseal_base|P1_gil3|appraisal\endcsname{300}
\expandafter\def\csname cv@g2.TPR_default|audioseal_base|P1_rand3|appraisal\endcsname{0.0233}
\expandafter\def\csname cvlo@g2.TPR_default|audioseal_base|P1_rand3|appraisal\endcsname{1.0}
\expandafter\def\csname cvhi@g2.TPR_default|audioseal_base|P1_rand3|appraisal\endcsname{4.0}
\expandafter\def\csname cvn@g2.TPR_default|audioseal_base|P1_rand3|appraisal\endcsname{7}
\expandafter\def\csname cvd@g2.TPR_default|audioseal_base|P1_rand3|appraisal\endcsname{300}
\expandafter\def\csname cv@g2.TPR_default|audioseal_base|P2_jbm10|appraisal\endcsname{0.19}
\expandafter\def\csname cvlo@g2.TPR_default|audioseal_base|P2_jbm10|appraisal\endcsname{13.7}
\expandafter\def\csname cvhi@g2.TPR_default|audioseal_base|P2_jbm10|appraisal\endcsname{24.8}
\expandafter\def\csname cvn@g2.TPR_default|audioseal_base|P2_jbm10|appraisal\endcsname{57}
\expandafter\def\csname cvd@g2.TPR_default|audioseal_base|P2_jbm10|appraisal\endcsname{300}
\expandafter\def\csname cv@g2.TPR_default|audioseal_base|P2_jbm5|appraisal\endcsname{0.137}
\expandafter\def\csname cvlo@g2.TPR_default|audioseal_base|P2_jbm5|appraisal\endcsname{9.5}
\expandafter\def\csname cvhi@g2.TPR_default|audioseal_base|P2_jbm5|appraisal\endcsname{18.2}
\expandafter\def\csname cvn@g2.TPR_default|audioseal_base|P2_jbm5|appraisal\endcsname{41}
\expandafter\def\csname cvd@g2.TPR_default|audioseal_base|P2_jbm5|appraisal\endcsname{300}
\expandafter\def\csname cv@g2.TPR_default|audioseal_base|P3_gil3|appraisal\endcsname{0.0333}
\expandafter\def\csname cvlo@g2.TPR_default|audioseal_base|P3_gil3|appraisal\endcsname{1.3}
\expandafter\def\csname cvhi@g2.TPR_default|audioseal_base|P3_gil3|appraisal\endcsname{5.6}
\expandafter\def\csname cvn@g2.TPR_default|audioseal_base|P3_gil3|appraisal\endcsname{10}
\expandafter\def\csname cvd@g2.TPR_default|audioseal_base|P3_gil3|appraisal\endcsname{300}
\expandafter\def\csname cv@g2.TPR_default|audioseal_base|P3_rand3|appraisal\endcsname{0.03}
\expandafter\def\csname cvlo@g2.TPR_default|audioseal_base|P3_rand3|appraisal\endcsname{1.0}
\expandafter\def\csname cvhi@g2.TPR_default|audioseal_base|P3_rand3|appraisal\endcsname{5.0}
\expandafter\def\csname cvn@g2.TPR_default|audioseal_base|P3_rand3|appraisal\endcsname{9}
\expandafter\def\csname cvd@g2.TPR_default|audioseal_base|P3_rand3|appraisal\endcsname{300}
\expandafter\def\csname cv@g2.TPR_default|audioseal_base|WB660|appraisal\endcsname{0.0033}
\expandafter\def\csname cvlo@g2.TPR_default|audioseal_base|WB660|appraisal\endcsname{0.0}
\expandafter\def\csname cvhi@g2.TPR_default|audioseal_base|WB660|appraisal\endcsname{1.0}
\expandafter\def\csname cvn@g2.TPR_default|audioseal_base|WB660|appraisal\endcsname{1}
\expandafter\def\csname cvd@g2.TPR_default|audioseal_base|WB660|appraisal\endcsname{300}
\expandafter\def\csname cv@g2.TPR_default|audioseal_base|WB885|appraisal\endcsname{0.0067}
\expandafter\def\csname cvlo@g2.TPR_default|audioseal_base|WB885|appraisal\endcsname{0.0}
\expandafter\def\csname cvhi@g2.TPR_default|audioseal_base|WB885|appraisal\endcsname{1.7}
\expandafter\def\csname cvn@g2.TPR_default|audioseal_base|WB885|appraisal\endcsname{2}
\expandafter\def\csname cvd@g2.TPR_default|audioseal_base|WB885|appraisal\endcsname{300}
\expandafter\def\csname cv@g2.TPR_default|audioseal_streaming_a0.5|AP_g722_WB1265|appraisal\endcsname{0}
\expandafter\def\csname cvlo@g2.TPR_default|audioseal_streaming_a0.5|AP_g722_WB1265|appraisal\endcsname{0.0}
\expandafter\def\csname cvhi@g2.TPR_default|audioseal_streaming_a0.5|AP_g722_WB1265|appraisal\endcsname{0.0}
\expandafter\def\csname cvn@g2.TPR_default|audioseal_streaming_a0.5|AP_g722_WB1265|appraisal\endcsname{0}
\expandafter\def\csname cvd@g2.TPR_default|audioseal_streaming_a0.5|AP_g722_WB1265|appraisal\endcsname{300}
\expandafter\def\csname cv@g2.TPR_default|audioseal_streaming_a0.5|AP_opus16|appraisal\endcsname{0}
\expandafter\def\csname cvlo@g2.TPR_default|audioseal_streaming_a0.5|AP_opus16|appraisal\endcsname{0.0}
\expandafter\def\csname cvhi@g2.TPR_default|audioseal_streaming_a0.5|AP_opus16|appraisal\endcsname{0.0}
\expandafter\def\csname cvn@g2.TPR_default|audioseal_streaming_a0.5|AP_opus16|appraisal\endcsname{0}
\expandafter\def\csname cvd@g2.TPR_default|audioseal_streaming_a0.5|AP_opus16|appraisal\endcsname{300}
\expandafter\def\csname cv@g2.TPR_default|audioseal_streaming_a0.5|AP_ulaw_G729|appraisal\endcsname{0}
\expandafter\def\csname cvlo@g2.TPR_default|audioseal_streaming_a0.5|AP_ulaw_G729|appraisal\endcsname{0.0}
\expandafter\def\csname cvhi@g2.TPR_default|audioseal_streaming_a0.5|AP_ulaw_G729|appraisal\endcsname{0.0}
\expandafter\def\csname cvn@g2.TPR_default|audioseal_streaming_a0.5|AP_ulaw_G729|appraisal\endcsname{0}
\expandafter\def\csname cvd@g2.TPR_default|audioseal_streaming_a0.5|AP_ulaw_G729|appraisal\endcsname{300}
\expandafter\def\csname cv@g2.TPR_default|audioseal_streaming_a0.5|AP_ulaw_NB122|appraisal\endcsname{0}
\expandafter\def\csname cvlo@g2.TPR_default|audioseal_streaming_a0.5|AP_ulaw_NB122|appraisal\endcsname{0.0}
\expandafter\def\csname cvhi@g2.TPR_default|audioseal_streaming_a0.5|AP_ulaw_NB122|appraisal\endcsname{0.0}
\expandafter\def\csname cvn@g2.TPR_default|audioseal_streaming_a0.5|AP_ulaw_NB122|appraisal\endcsname{0}
\expandafter\def\csname cvd@g2.TPR_default|audioseal_streaming_a0.5|AP_ulaw_NB122|appraisal\endcsname{300}
\expandafter\def\csname cv@g2.TPR_default|audioseal_streaming_a0.5|AP_ulaw_WB1265|appraisal\endcsname{0}
\expandafter\def\csname cvlo@g2.TPR_default|audioseal_streaming_a0.5|AP_ulaw_WB1265|appraisal\endcsname{0.0}
\expandafter\def\csname cvhi@g2.TPR_default|audioseal_streaming_a0.5|AP_ulaw_WB1265|appraisal\endcsname{0.0}
\expandafter\def\csname cvn@g2.TPR_default|audioseal_streaming_a0.5|AP_ulaw_WB1265|appraisal\endcsname{0}
\expandafter\def\csname cvd@g2.TPR_default|audioseal_streaming_a0.5|AP_ulaw_WB1265|appraisal\endcsname{300}
\expandafter\def\csname cv@g2.TPR_default|audioseal_streaming_a0.5|CA_jbm10|appraisal\endcsname{0.0633}
\expandafter\def\csname cvlo@g2.TPR_default|audioseal_streaming_a0.5|CA_jbm10|appraisal\endcsname{2.7}
\expandafter\def\csname cvhi@g2.TPR_default|audioseal_streaming_a0.5|CA_jbm10|appraisal\endcsname{10.7}
\expandafter\def\csname cvn@g2.TPR_default|audioseal_streaming_a0.5|CA_jbm10|appraisal\endcsname{19}
\expandafter\def\csname cvd@g2.TPR_default|audioseal_streaming_a0.5|CA_jbm10|appraisal\endcsname{300}
\expandafter\def\csname cv@g2.TPR_default|audioseal_streaming_a0.5|CA_jbm5|appraisal\endcsname{0.0367}
\expandafter\def\csname cvlo@g2.TPR_default|audioseal_streaming_a0.5|CA_jbm5|appraisal\endcsname{1.0}
\expandafter\def\csname cvhi@g2.TPR_default|audioseal_streaming_a0.5|CA_jbm5|appraisal\endcsname{7.3}
\expandafter\def\csname cvn@g2.TPR_default|audioseal_streaming_a0.5|CA_jbm5|appraisal\endcsname{11}
\expandafter\def\csname cvd@g2.TPR_default|audioseal_streaming_a0.5|CA_jbm5|appraisal\endcsname{300}
\expandafter\def\csname cv@g2.TPR_default|audioseal_streaming_a0.5|EVS_CA132|appraisal\endcsname{0}
\expandafter\def\csname cvlo@g2.TPR_default|audioseal_streaming_a0.5|EVS_CA132|appraisal\endcsname{0.0}
\expandafter\def\csname cvhi@g2.TPR_default|audioseal_streaming_a0.5|EVS_CA132|appraisal\endcsname{0.0}
\expandafter\def\csname cvn@g2.TPR_default|audioseal_streaming_a0.5|EVS_CA132|appraisal\endcsname{0}
\expandafter\def\csname cvd@g2.TPR_default|audioseal_streaming_a0.5|EVS_CA132|appraisal\endcsname{300}
\expandafter\def\csname cv@g2.TPR_default|audioseal_streaming_a0.5|EVS_IO1265|appraisal\endcsname{0.16}
\expandafter\def\csname cvlo@g2.TPR_default|audioseal_streaming_a0.5|EVS_IO1265|appraisal\endcsname{11.1}
\expandafter\def\csname cvhi@g2.TPR_default|audioseal_streaming_a0.5|EVS_IO1265|appraisal\endcsname{21.7}
\expandafter\def\csname cvn@g2.TPR_default|audioseal_streaming_a0.5|EVS_IO1265|appraisal\endcsname{48}
\expandafter\def\csname cvd@g2.TPR_default|audioseal_streaming_a0.5|EVS_IO1265|appraisal\endcsname{300}
\expandafter\def\csname cv@g2.TPR_default|audioseal_streaming_a0.5|EVS_SWB132|appraisal\endcsname{0.0033}
\expandafter\def\csname cvlo@g2.TPR_default|audioseal_streaming_a0.5|EVS_SWB132|appraisal\endcsname{0.0}
\expandafter\def\csname cvhi@g2.TPR_default|audioseal_streaming_a0.5|EVS_SWB132|appraisal\endcsname{1.0}
\expandafter\def\csname cvn@g2.TPR_default|audioseal_streaming_a0.5|EVS_SWB132|appraisal\endcsname{1}
\expandafter\def\csname cvd@g2.TPR_default|audioseal_streaming_a0.5|EVS_SWB132|appraisal\endcsname{300}
\expandafter\def\csname cv@g2.TPR_default|audioseal_streaming_a0.5|EVS_SWB244|appraisal\endcsname{0.957}
\expandafter\def\csname cvlo@g2.TPR_default|audioseal_streaming_a0.5|EVS_SWB244|appraisal\endcsname{93.0}
\expandafter\def\csname cvhi@g2.TPR_default|audioseal_streaming_a0.5|EVS_SWB244|appraisal\endcsname{98.0}
\expandafter\def\csname cvn@g2.TPR_default|audioseal_streaming_a0.5|EVS_SWB244|appraisal\endcsname{287}
\expandafter\def\csname cvd@g2.TPR_default|audioseal_streaming_a0.5|EVS_SWB244|appraisal\endcsname{300}
\expandafter\def\csname cv@g2.TPR_default|audioseal_streaming_a0.5|G729_gil3|appraisal\endcsname{0}
\expandafter\def\csname cvlo@g2.TPR_default|audioseal_streaming_a0.5|G729_gil3|appraisal\endcsname{0.0}
\expandafter\def\csname cvhi@g2.TPR_default|audioseal_streaming_a0.5|G729_gil3|appraisal\endcsname{0.0}
\expandafter\def\csname cvn@g2.TPR_default|audioseal_streaming_a0.5|G729_gil3|appraisal\endcsname{0}
\expandafter\def\csname cvd@g2.TPR_default|audioseal_streaming_a0.5|G729_gil3|appraisal\endcsname{300}
\expandafter\def\csname cv@g2.TPR_default|audioseal_streaming_a0.5|G729_rand3|appraisal\endcsname{0}
\expandafter\def\csname cvlo@g2.TPR_default|audioseal_streaming_a0.5|G729_rand3|appraisal\endcsname{0.0}
\expandafter\def\csname cvhi@g2.TPR_default|audioseal_streaming_a0.5|G729_rand3|appraisal\endcsname{0.0}
\expandafter\def\csname cvn@g2.TPR_default|audioseal_streaming_a0.5|G729_rand3|appraisal\endcsname{0}
\expandafter\def\csname cvd@g2.TPR_default|audioseal_streaming_a0.5|G729_rand3|appraisal\endcsname{300}
\expandafter\def\csname cv@g2.TPR_default|audioseal_streaming_a0.5|G729|appraisal\endcsname{0}
\expandafter\def\csname cvlo@g2.TPR_default|audioseal_streaming_a0.5|G729|appraisal\endcsname{0.0}
\expandafter\def\csname cvhi@g2.TPR_default|audioseal_streaming_a0.5|G729|appraisal\endcsname{0.0}
\expandafter\def\csname cvn@g2.TPR_default|audioseal_streaming_a0.5|G729|appraisal\endcsname{0}
\expandafter\def\csname cvd@g2.TPR_default|audioseal_streaming_a0.5|G729|appraisal\endcsname{300}
\expandafter\def\csname cv@g2.TPR_default|audioseal_streaming_a0.5|NB475|appraisal\endcsname{0}
\expandafter\def\csname cvlo@g2.TPR_default|audioseal_streaming_a0.5|NB475|appraisal\endcsname{0.0}
\expandafter\def\csname cvhi@g2.TPR_default|audioseal_streaming_a0.5|NB475|appraisal\endcsname{0.0}
\expandafter\def\csname cvn@g2.TPR_default|audioseal_streaming_a0.5|NB475|appraisal\endcsname{0}
\expandafter\def\csname cvd@g2.TPR_default|audioseal_streaming_a0.5|NB475|appraisal\endcsname{300}
\expandafter\def\csname cv@g2.TPR_default|audioseal_streaming_a0.5|NB59|appraisal\endcsname{0}
\expandafter\def\csname cvlo@g2.TPR_default|audioseal_streaming_a0.5|NB59|appraisal\endcsname{0.0}
\expandafter\def\csname cvhi@g2.TPR_default|audioseal_streaming_a0.5|NB59|appraisal\endcsname{0.0}
\expandafter\def\csname cvn@g2.TPR_default|audioseal_streaming_a0.5|NB59|appraisal\endcsname{0}
\expandafter\def\csname cvd@g2.TPR_default|audioseal_streaming_a0.5|NB59|appraisal\endcsname{300}
\expandafter\def\csname cv@g2.TPR_default|audioseal_streaming_a0.5|NB74|appraisal\endcsname{0}
\expandafter\def\csname cvlo@g2.TPR_default|audioseal_streaming_a0.5|NB74|appraisal\endcsname{0.0}
\expandafter\def\csname cvhi@g2.TPR_default|audioseal_streaming_a0.5|NB74|appraisal\endcsname{0.0}
\expandafter\def\csname cvn@g2.TPR_default|audioseal_streaming_a0.5|NB74|appraisal\endcsname{0}
\expandafter\def\csname cvd@g2.TPR_default|audioseal_streaming_a0.5|NB74|appraisal\endcsname{300}
\expandafter\def\csname cv@g2.TPR_default|audioseal_streaming_a0.5|OP24_rand3_fec|appraisal\endcsname{0}
\expandafter\def\csname cvlo@g2.TPR_default|audioseal_streaming_a0.5|OP24_rand3_fec|appraisal\endcsname{0.0}
\expandafter\def\csname cvhi@g2.TPR_default|audioseal_streaming_a0.5|OP24_rand3_fec|appraisal\endcsname{0.0}
\expandafter\def\csname cvn@g2.TPR_default|audioseal_streaming_a0.5|OP24_rand3_fec|appraisal\endcsname{0}
\expandafter\def\csname cvd@g2.TPR_default|audioseal_streaming_a0.5|OP24_rand3_fec|appraisal\endcsname{300}
\expandafter\def\csname cv@g2.TPR_default|audioseal_streaming_a0.5|OP24_rand3|appraisal\endcsname{0}
\expandafter\def\csname cvlo@g2.TPR_default|audioseal_streaming_a0.5|OP24_rand3|appraisal\endcsname{0.0}
\expandafter\def\csname cvhi@g2.TPR_default|audioseal_streaming_a0.5|OP24_rand3|appraisal\endcsname{0.0}
\expandafter\def\csname cvn@g2.TPR_default|audioseal_streaming_a0.5|OP24_rand3|appraisal\endcsname{0}
\expandafter\def\csname cvd@g2.TPR_default|audioseal_streaming_a0.5|OP24_rand3|appraisal\endcsname{300}
\expandafter\def\csname cv@g2.TPR_default|audioseal_streaming_a0.5|OP24|appraisal\endcsname{0}
\expandafter\def\csname cvlo@g2.TPR_default|audioseal_streaming_a0.5|OP24|appraisal\endcsname{0.0}
\expandafter\def\csname cvhi@g2.TPR_default|audioseal_streaming_a0.5|OP24|appraisal\endcsname{0.0}
\expandafter\def\csname cvn@g2.TPR_default|audioseal_streaming_a0.5|OP24|appraisal\endcsname{0}
\expandafter\def\csname cvd@g2.TPR_default|audioseal_streaming_a0.5|OP24|appraisal\endcsname{300}
\expandafter\def\csname cv@g2.TPR_default|audioseal_streaming_a0.5|P1_gil3|appraisal\endcsname{0}
\expandafter\def\csname cvlo@g2.TPR_default|audioseal_streaming_a0.5|P1_gil3|appraisal\endcsname{0.0}
\expandafter\def\csname cvhi@g2.TPR_default|audioseal_streaming_a0.5|P1_gil3|appraisal\endcsname{0.0}
\expandafter\def\csname cvn@g2.TPR_default|audioseal_streaming_a0.5|P1_gil3|appraisal\endcsname{0}
\expandafter\def\csname cvd@g2.TPR_default|audioseal_streaming_a0.5|P1_gil3|appraisal\endcsname{300}
\expandafter\def\csname cv@g2.TPR_default|audioseal_streaming_a0.5|P1_rand3|appraisal\endcsname{0}
\expandafter\def\csname cvlo@g2.TPR_default|audioseal_streaming_a0.5|P1_rand3|appraisal\endcsname{0.0}
\expandafter\def\csname cvhi@g2.TPR_default|audioseal_streaming_a0.5|P1_rand3|appraisal\endcsname{0.0}
\expandafter\def\csname cvn@g2.TPR_default|audioseal_streaming_a0.5|P1_rand3|appraisal\endcsname{0}
\expandafter\def\csname cvd@g2.TPR_default|audioseal_streaming_a0.5|P1_rand3|appraisal\endcsname{300}
\expandafter\def\csname cv@g2.TPR_default|audioseal_streaming_a0.5|P2_jbm10|appraisal\endcsname{0.153}
\expandafter\def\csname cvlo@g2.TPR_default|audioseal_streaming_a0.5|P2_jbm10|appraisal\endcsname{10.1}
\expandafter\def\csname cvhi@g2.TPR_default|audioseal_streaming_a0.5|P2_jbm10|appraisal\endcsname{20.7}
\expandafter\def\csname cvn@g2.TPR_default|audioseal_streaming_a0.5|P2_jbm10|appraisal\endcsname{46}
\expandafter\def\csname cvd@g2.TPR_default|audioseal_streaming_a0.5|P2_jbm10|appraisal\endcsname{300}
\expandafter\def\csname cv@g2.TPR_default|audioseal_streaming_a0.5|P2_jbm5|appraisal\endcsname{0.103}
\expandafter\def\csname cvlo@g2.TPR_default|audioseal_streaming_a0.5|P2_jbm5|appraisal\endcsname{6.6}
\expandafter\def\csname cvhi@g2.TPR_default|audioseal_streaming_a0.5|P2_jbm5|appraisal\endcsname{14.1}
\expandafter\def\csname cvn@g2.TPR_default|audioseal_streaming_a0.5|P2_jbm5|appraisal\endcsname{31}
\expandafter\def\csname cvd@g2.TPR_default|audioseal_streaming_a0.5|P2_jbm5|appraisal\endcsname{300}
\expandafter\def\csname cv@g2.TPR_default|audioseal_streaming_a0.5|P3_gil3|appraisal\endcsname{0}
\expandafter\def\csname cvlo@g2.TPR_default|audioseal_streaming_a0.5|P3_gil3|appraisal\endcsname{0.0}
\expandafter\def\csname cvhi@g2.TPR_default|audioseal_streaming_a0.5|P3_gil3|appraisal\endcsname{0.0}
\expandafter\def\csname cvn@g2.TPR_default|audioseal_streaming_a0.5|P3_gil3|appraisal\endcsname{0}
\expandafter\def\csname cvd@g2.TPR_default|audioseal_streaming_a0.5|P3_gil3|appraisal\endcsname{300}
\expandafter\def\csname cv@g2.TPR_default|audioseal_streaming_a0.5|P3_rand3|appraisal\endcsname{0}
\expandafter\def\csname cvlo@g2.TPR_default|audioseal_streaming_a0.5|P3_rand3|appraisal\endcsname{0.0}
\expandafter\def\csname cvhi@g2.TPR_default|audioseal_streaming_a0.5|P3_rand3|appraisal\endcsname{0.0}
\expandafter\def\csname cvn@g2.TPR_default|audioseal_streaming_a0.5|P3_rand3|appraisal\endcsname{0}
\expandafter\def\csname cvd@g2.TPR_default|audioseal_streaming_a0.5|P3_rand3|appraisal\endcsname{300}
\expandafter\def\csname cv@g2.TPR_default|audioseal_streaming_a0.5|WB660|appraisal\endcsname{0}
\expandafter\def\csname cvlo@g2.TPR_default|audioseal_streaming_a0.5|WB660|appraisal\endcsname{0.0}
\expandafter\def\csname cvhi@g2.TPR_default|audioseal_streaming_a0.5|WB660|appraisal\endcsname{0.0}
\expandafter\def\csname cvn@g2.TPR_default|audioseal_streaming_a0.5|WB660|appraisal\endcsname{0}
\expandafter\def\csname cvd@g2.TPR_default|audioseal_streaming_a0.5|WB660|appraisal\endcsname{300}
\expandafter\def\csname cv@g2.TPR_default|audioseal_streaming_a0.5|WB885|appraisal\endcsname{0}
\expandafter\def\csname cvlo@g2.TPR_default|audioseal_streaming_a0.5|WB885|appraisal\endcsname{0.0}
\expandafter\def\csname cvhi@g2.TPR_default|audioseal_streaming_a0.5|WB885|appraisal\endcsname{0.0}
\expandafter\def\csname cvn@g2.TPR_default|audioseal_streaming_a0.5|WB885|appraisal\endcsname{0}
\expandafter\def\csname cvd@g2.TPR_default|audioseal_streaming_a0.5|WB885|appraisal\endcsname{300}
\expandafter\def\csname cv@g2.TPR_default|audioseal_streaming|AP_g722_WB1265|appraisal\endcsname{0}
\expandafter\def\csname cvlo@g2.TPR_default|audioseal_streaming|AP_g722_WB1265|appraisal\endcsname{0.0}
\expandafter\def\csname cvhi@g2.TPR_default|audioseal_streaming|AP_g722_WB1265|appraisal\endcsname{0.0}
\expandafter\def\csname cvn@g2.TPR_default|audioseal_streaming|AP_g722_WB1265|appraisal\endcsname{0}
\expandafter\def\csname cvd@g2.TPR_default|audioseal_streaming|AP_g722_WB1265|appraisal\endcsname{300}
\expandafter\def\csname cv@g2.TPR_default|audioseal_streaming|AP_opus16|appraisal\endcsname{0}
\expandafter\def\csname cvlo@g2.TPR_default|audioseal_streaming|AP_opus16|appraisal\endcsname{0.0}
\expandafter\def\csname cvhi@g2.TPR_default|audioseal_streaming|AP_opus16|appraisal\endcsname{0.0}
\expandafter\def\csname cvn@g2.TPR_default|audioseal_streaming|AP_opus16|appraisal\endcsname{0}
\expandafter\def\csname cvd@g2.TPR_default|audioseal_streaming|AP_opus16|appraisal\endcsname{300}
\expandafter\def\csname cv@g2.TPR_default|audioseal_streaming|AP_ulaw_G729|appraisal\endcsname{0}
\expandafter\def\csname cvlo@g2.TPR_default|audioseal_streaming|AP_ulaw_G729|appraisal\endcsname{0.0}
\expandafter\def\csname cvhi@g2.TPR_default|audioseal_streaming|AP_ulaw_G729|appraisal\endcsname{0.0}
\expandafter\def\csname cvn@g2.TPR_default|audioseal_streaming|AP_ulaw_G729|appraisal\endcsname{0}
\expandafter\def\csname cvd@g2.TPR_default|audioseal_streaming|AP_ulaw_G729|appraisal\endcsname{300}
\expandafter\def\csname cv@g2.TPR_default|audioseal_streaming|AP_ulaw_NB122|appraisal\endcsname{0}
\expandafter\def\csname cvlo@g2.TPR_default|audioseal_streaming|AP_ulaw_NB122|appraisal\endcsname{0.0}
\expandafter\def\csname cvhi@g2.TPR_default|audioseal_streaming|AP_ulaw_NB122|appraisal\endcsname{0.0}
\expandafter\def\csname cvn@g2.TPR_default|audioseal_streaming|AP_ulaw_NB122|appraisal\endcsname{0}
\expandafter\def\csname cvd@g2.TPR_default|audioseal_streaming|AP_ulaw_NB122|appraisal\endcsname{300}
\expandafter\def\csname cv@g2.TPR_default|audioseal_streaming|AP_ulaw_WB1265|appraisal\endcsname{0}
\expandafter\def\csname cvlo@g2.TPR_default|audioseal_streaming|AP_ulaw_WB1265|appraisal\endcsname{0.0}
\expandafter\def\csname cvhi@g2.TPR_default|audioseal_streaming|AP_ulaw_WB1265|appraisal\endcsname{0.0}
\expandafter\def\csname cvn@g2.TPR_default|audioseal_streaming|AP_ulaw_WB1265|appraisal\endcsname{0}
\expandafter\def\csname cvd@g2.TPR_default|audioseal_streaming|AP_ulaw_WB1265|appraisal\endcsname{300}
\expandafter\def\csname cv@g2.TPR_default|audioseal_streaming|CA_jbm10|appraisal\endcsname{0.187}
\expandafter\def\csname cvlo@g2.TPR_default|audioseal_streaming|CA_jbm10|appraisal\endcsname{13.2}
\expandafter\def\csname cvhi@g2.TPR_default|audioseal_streaming|CA_jbm10|appraisal\endcsname{24.8}
\expandafter\def\csname cvn@g2.TPR_default|audioseal_streaming|CA_jbm10|appraisal\endcsname{56}
\expandafter\def\csname cvd@g2.TPR_default|audioseal_streaming|CA_jbm10|appraisal\endcsname{300}
\expandafter\def\csname cv@g2.TPR_default|audioseal_streaming|CA_jbm5|appraisal\endcsname{0.11}
\expandafter\def\csname cvlo@g2.TPR_default|audioseal_streaming|CA_jbm5|appraisal\endcsname{6.7}
\expandafter\def\csname cvhi@g2.TPR_default|audioseal_streaming|CA_jbm5|appraisal\endcsname{16.0}
\expandafter\def\csname cvn@g2.TPR_default|audioseal_streaming|CA_jbm5|appraisal\endcsname{33}
\expandafter\def\csname cvd@g2.TPR_default|audioseal_streaming|CA_jbm5|appraisal\endcsname{300}
\expandafter\def\csname cv@g2.TPR_default|audioseal_streaming|EVS_CA132|appraisal\endcsname{0.01}
\expandafter\def\csname cvlo@g2.TPR_default|audioseal_streaming|EVS_CA132|appraisal\endcsname{0.0}
\expandafter\def\csname cvhi@g2.TPR_default|audioseal_streaming|EVS_CA132|appraisal\endcsname{2.7}
\expandafter\def\csname cvn@g2.TPR_default|audioseal_streaming|EVS_CA132|appraisal\endcsname{3}
\expandafter\def\csname cvd@g2.TPR_default|audioseal_streaming|EVS_CA132|appraisal\endcsname{300}
\expandafter\def\csname cv@g2.TPR_default|audioseal_streaming|EVS_IO1265|appraisal\endcsname{0.993}
\expandafter\def\csname cvlo@g2.TPR_default|audioseal_streaming|EVS_IO1265|appraisal\endcsname{98.3}
\expandafter\def\csname cvhi@g2.TPR_default|audioseal_streaming|EVS_IO1265|appraisal\endcsname{100.0}
\expandafter\def\csname cvn@g2.TPR_default|audioseal_streaming|EVS_IO1265|appraisal\endcsname{298}
\expandafter\def\csname cvd@g2.TPR_default|audioseal_streaming|EVS_IO1265|appraisal\endcsname{300}
\expandafter\def\csname cv@g2.TPR_default|audioseal_streaming|EVS_SWB132|appraisal\endcsname{0.13}
\expandafter\def\csname cvlo@g2.TPR_default|audioseal_streaming|EVS_SWB132|appraisal\endcsname{8.8}
\expandafter\def\csname cvhi@g2.TPR_default|audioseal_streaming|EVS_SWB132|appraisal\endcsname{17.6}
\expandafter\def\csname cvn@g2.TPR_default|audioseal_streaming|EVS_SWB132|appraisal\endcsname{39}
\expandafter\def\csname cvd@g2.TPR_default|audioseal_streaming|EVS_SWB132|appraisal\endcsname{300}
\expandafter\def\csname cv@g2.TPR_default|audioseal_streaming|EVS_SWB244|appraisal\endcsname{1}
\expandafter\def\csname cvlo@g2.TPR_default|audioseal_streaming|EVS_SWB244|appraisal\endcsname{100.0}
\expandafter\def\csname cvhi@g2.TPR_default|audioseal_streaming|EVS_SWB244|appraisal\endcsname{100.0}
\expandafter\def\csname cvn@g2.TPR_default|audioseal_streaming|EVS_SWB244|appraisal\endcsname{300}
\expandafter\def\csname cvd@g2.TPR_default|audioseal_streaming|EVS_SWB244|appraisal\endcsname{300}
\expandafter\def\csname cv@g2.TPR_default|audioseal_streaming|G729_gil3|appraisal\endcsname{0}
\expandafter\def\csname cvlo@g2.TPR_default|audioseal_streaming|G729_gil3|appraisal\endcsname{0.0}
\expandafter\def\csname cvhi@g2.TPR_default|audioseal_streaming|G729_gil3|appraisal\endcsname{0.0}
\expandafter\def\csname cvn@g2.TPR_default|audioseal_streaming|G729_gil3|appraisal\endcsname{0}
\expandafter\def\csname cvd@g2.TPR_default|audioseal_streaming|G729_gil3|appraisal\endcsname{300}
\expandafter\def\csname cv@g2.TPR_default|audioseal_streaming|G729_rand3|appraisal\endcsname{0}
\expandafter\def\csname cvlo@g2.TPR_default|audioseal_streaming|G729_rand3|appraisal\endcsname{0.0}
\expandafter\def\csname cvhi@g2.TPR_default|audioseal_streaming|G729_rand3|appraisal\endcsname{0.0}
\expandafter\def\csname cvn@g2.TPR_default|audioseal_streaming|G729_rand3|appraisal\endcsname{0}
\expandafter\def\csname cvd@g2.TPR_default|audioseal_streaming|G729_rand3|appraisal\endcsname{300}
\expandafter\def\csname cv@g2.TPR_default|audioseal_streaming|G729|appraisal\endcsname{0}
\expandafter\def\csname cvlo@g2.TPR_default|audioseal_streaming|G729|appraisal\endcsname{0.0}
\expandafter\def\csname cvhi@g2.TPR_default|audioseal_streaming|G729|appraisal\endcsname{0.0}
\expandafter\def\csname cvn@g2.TPR_default|audioseal_streaming|G729|appraisal\endcsname{0}
\expandafter\def\csname cvd@g2.TPR_default|audioseal_streaming|G729|appraisal\endcsname{300}
\expandafter\def\csname cv@g2.TPR_default|audioseal_streaming|NB475|appraisal\endcsname{0}
\expandafter\def\csname cvlo@g2.TPR_default|audioseal_streaming|NB475|appraisal\endcsname{0.0}
\expandafter\def\csname cvhi@g2.TPR_default|audioseal_streaming|NB475|appraisal\endcsname{0.0}
\expandafter\def\csname cvn@g2.TPR_default|audioseal_streaming|NB475|appraisal\endcsname{0}
\expandafter\def\csname cvd@g2.TPR_default|audioseal_streaming|NB475|appraisal\endcsname{300}
\expandafter\def\csname cv@g2.TPR_default|audioseal_streaming|NB59|appraisal\endcsname{0}
\expandafter\def\csname cvlo@g2.TPR_default|audioseal_streaming|NB59|appraisal\endcsname{0.0}
\expandafter\def\csname cvhi@g2.TPR_default|audioseal_streaming|NB59|appraisal\endcsname{0.0}
\expandafter\def\csname cvn@g2.TPR_default|audioseal_streaming|NB59|appraisal\endcsname{0}
\expandafter\def\csname cvd@g2.TPR_default|audioseal_streaming|NB59|appraisal\endcsname{300}
\expandafter\def\csname cv@g2.TPR_default|audioseal_streaming|NB74|appraisal\endcsname{0}
\expandafter\def\csname cvlo@g2.TPR_default|audioseal_streaming|NB74|appraisal\endcsname{0.0}
\expandafter\def\csname cvhi@g2.TPR_default|audioseal_streaming|NB74|appraisal\endcsname{0.0}
\expandafter\def\csname cvn@g2.TPR_default|audioseal_streaming|NB74|appraisal\endcsname{0}
\expandafter\def\csname cvd@g2.TPR_default|audioseal_streaming|NB74|appraisal\endcsname{300}
\expandafter\def\csname cv@g2.TPR_default|audioseal_streaming|OP24_rand3_fec|appraisal\endcsname{0.0033}
\expandafter\def\csname cvlo@g2.TPR_default|audioseal_streaming|OP24_rand3_fec|appraisal\endcsname{0.0}
\expandafter\def\csname cvhi@g2.TPR_default|audioseal_streaming|OP24_rand3_fec|appraisal\endcsname{1.0}
\expandafter\def\csname cvn@g2.TPR_default|audioseal_streaming|OP24_rand3_fec|appraisal\endcsname{1}
\expandafter\def\csname cvd@g2.TPR_default|audioseal_streaming|OP24_rand3_fec|appraisal\endcsname{300}
\expandafter\def\csname cv@g2.TPR_default|audioseal_streaming|OP24_rand3|appraisal\endcsname{0.18}
\expandafter\def\csname cvlo@g2.TPR_default|audioseal_streaming|OP24_rand3|appraisal\endcsname{13.0}
\expandafter\def\csname cvhi@g2.TPR_default|audioseal_streaming|OP24_rand3|appraisal\endcsname{23.7}
\expandafter\def\csname cvn@g2.TPR_default|audioseal_streaming|OP24_rand3|appraisal\endcsname{54}
\expandafter\def\csname cvd@g2.TPR_default|audioseal_streaming|OP24_rand3|appraisal\endcsname{300}
\expandafter\def\csname cv@g2.TPR_default|audioseal_streaming|OP24|appraisal\endcsname{0.197}
\expandafter\def\csname cvlo@g2.TPR_default|audioseal_streaming|OP24|appraisal\endcsname{14.9}
\expandafter\def\csname cvhi@g2.TPR_default|audioseal_streaming|OP24|appraisal\endcsname{25.0}
\expandafter\def\csname cvn@g2.TPR_default|audioseal_streaming|OP24|appraisal\endcsname{59}
\expandafter\def\csname cvd@g2.TPR_default|audioseal_streaming|OP24|appraisal\endcsname{300}
\expandafter\def\csname cv@g2.TPR_default|audioseal_streaming|P1_gil3|appraisal\endcsname{0}
\expandafter\def\csname cvlo@g2.TPR_default|audioseal_streaming|P1_gil3|appraisal\endcsname{0.0}
\expandafter\def\csname cvhi@g2.TPR_default|audioseal_streaming|P1_gil3|appraisal\endcsname{0.0}
\expandafter\def\csname cvn@g2.TPR_default|audioseal_streaming|P1_gil3|appraisal\endcsname{0}
\expandafter\def\csname cvd@g2.TPR_default|audioseal_streaming|P1_gil3|appraisal\endcsname{300}
\expandafter\def\csname cv@g2.TPR_default|audioseal_streaming|P1_rand3|appraisal\endcsname{0}
\expandafter\def\csname cvlo@g2.TPR_default|audioseal_streaming|P1_rand3|appraisal\endcsname{0.0}
\expandafter\def\csname cvhi@g2.TPR_default|audioseal_streaming|P1_rand3|appraisal\endcsname{0.0}
\expandafter\def\csname cvn@g2.TPR_default|audioseal_streaming|P1_rand3|appraisal\endcsname{0}
\expandafter\def\csname cvd@g2.TPR_default|audioseal_streaming|P1_rand3|appraisal\endcsname{300}
\expandafter\def\csname cv@g2.TPR_default|audioseal_streaming|P2_jbm10|appraisal\endcsname{0.74}
\expandafter\def\csname cvlo@g2.TPR_default|audioseal_streaming|P2_jbm10|appraisal\endcsname{68.8}
\expandafter\def\csname cvhi@g2.TPR_default|audioseal_streaming|P2_jbm10|appraisal\endcsname{79.2}
\expandafter\def\csname cvn@g2.TPR_default|audioseal_streaming|P2_jbm10|appraisal\endcsname{222}
\expandafter\def\csname cvd@g2.TPR_default|audioseal_streaming|P2_jbm10|appraisal\endcsname{300}
\expandafter\def\csname cv@g2.TPR_default|audioseal_streaming|P2_jbm5|appraisal\endcsname{0.55}
\expandafter\def\csname cvlo@g2.TPR_default|audioseal_streaming|P2_jbm5|appraisal\endcsname{49.2}
\expandafter\def\csname cvhi@g2.TPR_default|audioseal_streaming|P2_jbm5|appraisal\endcsname{60.5}
\expandafter\def\csname cvn@g2.TPR_default|audioseal_streaming|P2_jbm5|appraisal\endcsname{165}
\expandafter\def\csname cvd@g2.TPR_default|audioseal_streaming|P2_jbm5|appraisal\endcsname{300}
\expandafter\def\csname cv@g2.TPR_default|audioseal_streaming|P3_gil3|appraisal\endcsname{0}
\expandafter\def\csname cvlo@g2.TPR_default|audioseal_streaming|P3_gil3|appraisal\endcsname{0.0}
\expandafter\def\csname cvhi@g2.TPR_default|audioseal_streaming|P3_gil3|appraisal\endcsname{0.0}
\expandafter\def\csname cvn@g2.TPR_default|audioseal_streaming|P3_gil3|appraisal\endcsname{0}
\expandafter\def\csname cvd@g2.TPR_default|audioseal_streaming|P3_gil3|appraisal\endcsname{300}
\expandafter\def\csname cv@g2.TPR_default|audioseal_streaming|P3_rand3|appraisal\endcsname{0}
\expandafter\def\csname cvlo@g2.TPR_default|audioseal_streaming|P3_rand3|appraisal\endcsname{0.0}
\expandafter\def\csname cvhi@g2.TPR_default|audioseal_streaming|P3_rand3|appraisal\endcsname{0.0}
\expandafter\def\csname cvn@g2.TPR_default|audioseal_streaming|P3_rand3|appraisal\endcsname{0}
\expandafter\def\csname cvd@g2.TPR_default|audioseal_streaming|P3_rand3|appraisal\endcsname{300}
\expandafter\def\csname cv@g2.TPR_default|audioseal_streaming|WB660|appraisal\endcsname{0}
\expandafter\def\csname cvlo@g2.TPR_default|audioseal_streaming|WB660|appraisal\endcsname{0.0}
\expandafter\def\csname cvhi@g2.TPR_default|audioseal_streaming|WB660|appraisal\endcsname{0.0}
\expandafter\def\csname cvn@g2.TPR_default|audioseal_streaming|WB660|appraisal\endcsname{0}
\expandafter\def\csname cvd@g2.TPR_default|audioseal_streaming|WB660|appraisal\endcsname{300}
\expandafter\def\csname cv@g2.TPR_default|audioseal_streaming|WB885|appraisal\endcsname{0}
\expandafter\def\csname cvlo@g2.TPR_default|audioseal_streaming|WB885|appraisal\endcsname{0.0}
\expandafter\def\csname cvhi@g2.TPR_default|audioseal_streaming|WB885|appraisal\endcsname{0.0}
\expandafter\def\csname cvn@g2.TPR_default|audioseal_streaming|WB885|appraisal\endcsname{0}
\expandafter\def\csname cvd@g2.TPR_default|audioseal_streaming|WB885|appraisal\endcsname{300}
\expandafter\def\csname cv@g2.TPR_default|aware_tol9|AP_g722_WB1265|appraisal\endcsname{0.363}
\expandafter\def\csname cvlo@g2.TPR_default|aware_tol9|AP_g722_WB1265|appraisal\endcsname{30.3}
\expandafter\def\csname cvhi@g2.TPR_default|aware_tol9|AP_g722_WB1265|appraisal\endcsname{42.3}
\expandafter\def\csname cvn@g2.TPR_default|aware_tol9|AP_g722_WB1265|appraisal\endcsname{109}
\expandafter\def\csname cvd@g2.TPR_default|aware_tol9|AP_g722_WB1265|appraisal\endcsname{300}
\expandafter\def\csname cv@g2.TPR_default|aware_tol9|AP_opus16|appraisal\endcsname{0.723}
\expandafter\def\csname cvlo@g2.TPR_default|aware_tol9|AP_opus16|appraisal\endcsname{67.2}
\expandafter\def\csname cvhi@g2.TPR_default|aware_tol9|AP_opus16|appraisal\endcsname{77.6}
\expandafter\def\csname cvn@g2.TPR_default|aware_tol9|AP_opus16|appraisal\endcsname{217}
\expandafter\def\csname cvd@g2.TPR_default|aware_tol9|AP_opus16|appraisal\endcsname{300}
\expandafter\def\csname cv@g2.TPR_default|aware_tol9|AP_ulaw_G729|appraisal\endcsname{0.02}
\expandafter\def\csname cvlo@g2.TPR_default|aware_tol9|AP_ulaw_G729|appraisal\endcsname{0.7}
\expandafter\def\csname cvhi@g2.TPR_default|aware_tol9|AP_ulaw_G729|appraisal\endcsname{3.7}
\expandafter\def\csname cvn@g2.TPR_default|aware_tol9|AP_ulaw_G729|appraisal\endcsname{6}
\expandafter\def\csname cvd@g2.TPR_default|aware_tol9|AP_ulaw_G729|appraisal\endcsname{300}
\expandafter\def\csname cv@g2.TPR_default|aware_tol9|AP_ulaw_NB122|appraisal\endcsname{0.323}
\expandafter\def\csname cvlo@g2.TPR_default|aware_tol9|AP_ulaw_NB122|appraisal\endcsname{25.8}
\expandafter\def\csname cvhi@g2.TPR_default|aware_tol9|AP_ulaw_NB122|appraisal\endcsname{38.9}
\expandafter\def\csname cvn@g2.TPR_default|aware_tol9|AP_ulaw_NB122|appraisal\endcsname{97}
\expandafter\def\csname cvd@g2.TPR_default|aware_tol9|AP_ulaw_NB122|appraisal\endcsname{300}
\expandafter\def\csname cv@g2.TPR_default|aware_tol9|AP_ulaw_WB1265|appraisal\endcsname{0.427}
\expandafter\def\csname cvlo@g2.TPR_default|aware_tol9|AP_ulaw_WB1265|appraisal\endcsname{37.1}
\expandafter\def\csname cvhi@g2.TPR_default|aware_tol9|AP_ulaw_WB1265|appraisal\endcsname{48.3}
\expandafter\def\csname cvn@g2.TPR_default|aware_tol9|AP_ulaw_WB1265|appraisal\endcsname{128}
\expandafter\def\csname cvd@g2.TPR_default|aware_tol9|AP_ulaw_WB1265|appraisal\endcsname{300}
\expandafter\def\csname cv@g2.TPR_default|aware_tol9|CA_jbm10|appraisal\endcsname{0.0433}
\expandafter\def\csname cvlo@g2.TPR_default|aware_tol9|CA_jbm10|appraisal\endcsname{2.0}
\expandafter\def\csname cvhi@g2.TPR_default|aware_tol9|CA_jbm10|appraisal\endcsname{7.0}
\expandafter\def\csname cvn@g2.TPR_default|aware_tol9|CA_jbm10|appraisal\endcsname{13}
\expandafter\def\csname cvd@g2.TPR_default|aware_tol9|CA_jbm10|appraisal\endcsname{300}
\expandafter\def\csname cv@g2.TPR_default|aware_tol9|CA_jbm5|appraisal\endcsname{0.0633}
\expandafter\def\csname cvlo@g2.TPR_default|aware_tol9|CA_jbm5|appraisal\endcsname{3.6}
\expandafter\def\csname cvhi@g2.TPR_default|aware_tol9|CA_jbm5|appraisal\endcsname{9.4}
\expandafter\def\csname cvn@g2.TPR_default|aware_tol9|CA_jbm5|appraisal\endcsname{19}
\expandafter\def\csname cvd@g2.TPR_default|aware_tol9|CA_jbm5|appraisal\endcsname{300}
\expandafter\def\csname cv@g2.TPR_default|aware_tol9|EVS_CA132|appraisal\endcsname{0.1}
\expandafter\def\csname cvlo@g2.TPR_default|aware_tol9|EVS_CA132|appraisal\endcsname{6.3}
\expandafter\def\csname cvhi@g2.TPR_default|aware_tol9|EVS_CA132|appraisal\endcsname{14.1}
\expandafter\def\csname cvn@g2.TPR_default|aware_tol9|EVS_CA132|appraisal\endcsname{30}
\expandafter\def\csname cvd@g2.TPR_default|aware_tol9|EVS_CA132|appraisal\endcsname{300}
\expandafter\def\csname cv@g2.TPR_default|aware_tol9|EVS_IO1265|appraisal\endcsname{0.453}
\expandafter\def\csname cvlo@g2.TPR_default|aware_tol9|EVS_IO1265|appraisal\endcsname{39.2}
\expandafter\def\csname cvhi@g2.TPR_default|aware_tol9|EVS_IO1265|appraisal\endcsname{51.5}
\expandafter\def\csname cvn@g2.TPR_default|aware_tol9|EVS_IO1265|appraisal\endcsname{136}
\expandafter\def\csname cvd@g2.TPR_default|aware_tol9|EVS_IO1265|appraisal\endcsname{300}
\expandafter\def\csname cv@g2.TPR_default|aware_tol9|EVS_SWB132|appraisal\endcsname{0.367}
\expandafter\def\csname cvlo@g2.TPR_default|aware_tol9|EVS_SWB132|appraisal\endcsname{30.6}
\expandafter\def\csname cvhi@g2.TPR_default|aware_tol9|EVS_SWB132|appraisal\endcsname{43.2}
\expandafter\def\csname cvn@g2.TPR_default|aware_tol9|EVS_SWB132|appraisal\endcsname{110}
\expandafter\def\csname cvd@g2.TPR_default|aware_tol9|EVS_SWB132|appraisal\endcsname{300}
\expandafter\def\csname cv@g2.TPR_default|aware_tol9|EVS_SWB244|appraisal\endcsname{0.96}
\expandafter\def\csname cvlo@g2.TPR_default|aware_tol9|EVS_SWB244|appraisal\endcsname{94.0}
\expandafter\def\csname cvhi@g2.TPR_default|aware_tol9|EVS_SWB244|appraisal\endcsname{98.0}
\expandafter\def\csname cvn@g2.TPR_default|aware_tol9|EVS_SWB244|appraisal\endcsname{288}
\expandafter\def\csname cvd@g2.TPR_default|aware_tol9|EVS_SWB244|appraisal\endcsname{300}
\expandafter\def\csname cv@g2.TPR_default|aware_tol9|G729_gil3|appraisal\endcsname{0.0067}
\expandafter\def\csname cvlo@g2.TPR_default|aware_tol9|G729_gil3|appraisal\endcsname{0.0}
\expandafter\def\csname cvhi@g2.TPR_default|aware_tol9|G729_gil3|appraisal\endcsname{1.7}
\expandafter\def\csname cvn@g2.TPR_default|aware_tol9|G729_gil3|appraisal\endcsname{2}
\expandafter\def\csname cvd@g2.TPR_default|aware_tol9|G729_gil3|appraisal\endcsname{300}
\expandafter\def\csname cv@g2.TPR_default|aware_tol9|G729_rand3|appraisal\endcsname{0.0067}
\expandafter\def\csname cvlo@g2.TPR_default|aware_tol9|G729_rand3|appraisal\endcsname{0.0}
\expandafter\def\csname cvhi@g2.TPR_default|aware_tol9|G729_rand3|appraisal\endcsname{1.7}
\expandafter\def\csname cvn@g2.TPR_default|aware_tol9|G729_rand3|appraisal\endcsname{2}
\expandafter\def\csname cvd@g2.TPR_default|aware_tol9|G729_rand3|appraisal\endcsname{300}
\expandafter\def\csname cv@g2.TPR_default|aware_tol9|G729|appraisal\endcsname{0.0067}
\expandafter\def\csname cvlo@g2.TPR_default|aware_tol9|G729|appraisal\endcsname{0.0}
\expandafter\def\csname cvhi@g2.TPR_default|aware_tol9|G729|appraisal\endcsname{1.7}
\expandafter\def\csname cvn@g2.TPR_default|aware_tol9|G729|appraisal\endcsname{2}
\expandafter\def\csname cvd@g2.TPR_default|aware_tol9|G729|appraisal\endcsname{300}
\expandafter\def\csname cv@g2.TPR_default|aware_tol9|NB475|appraisal\endcsname{0}
\expandafter\def\csname cvlo@g2.TPR_default|aware_tol9|NB475|appraisal\endcsname{0.0}
\expandafter\def\csname cvhi@g2.TPR_default|aware_tol9|NB475|appraisal\endcsname{0.0}
\expandafter\def\csname cvn@g2.TPR_default|aware_tol9|NB475|appraisal\endcsname{0}
\expandafter\def\csname cvd@g2.TPR_default|aware_tol9|NB475|appraisal\endcsname{300}
\expandafter\def\csname cv@g2.TPR_default|aware_tol9|NB59|appraisal\endcsname{0}
\expandafter\def\csname cvlo@g2.TPR_default|aware_tol9|NB59|appraisal\endcsname{0.0}
\expandafter\def\csname cvhi@g2.TPR_default|aware_tol9|NB59|appraisal\endcsname{0.0}
\expandafter\def\csname cvn@g2.TPR_default|aware_tol9|NB59|appraisal\endcsname{0}
\expandafter\def\csname cvd@g2.TPR_default|aware_tol9|NB59|appraisal\endcsname{300}
\expandafter\def\csname cv@g2.TPR_default|aware_tol9|NB74|appraisal\endcsname{0.0233}
\expandafter\def\csname cvlo@g2.TPR_default|aware_tol9|NB74|appraisal\endcsname{1.0}
\expandafter\def\csname cvhi@g2.TPR_default|aware_tol9|NB74|appraisal\endcsname{4.0}
\expandafter\def\csname cvn@g2.TPR_default|aware_tol9|NB74|appraisal\endcsname{7}
\expandafter\def\csname cvd@g2.TPR_default|aware_tol9|NB74|appraisal\endcsname{300}
\expandafter\def\csname cv@g2.TPR_default|aware_tol9|OP24_rand3_fec|appraisal\endcsname{0.793}
\expandafter\def\csname cvlo@g2.TPR_default|aware_tol9|OP24_rand3_fec|appraisal\endcsname{75.0}
\expandafter\def\csname cvhi@g2.TPR_default|aware_tol9|OP24_rand3_fec|appraisal\endcsname{83.6}
\expandafter\def\csname cvn@g2.TPR_default|aware_tol9|OP24_rand3_fec|appraisal\endcsname{238}
\expandafter\def\csname cvd@g2.TPR_default|aware_tol9|OP24_rand3_fec|appraisal\endcsname{300}
\expandafter\def\csname cv@g2.TPR_default|aware_tol9|OP24_rand3|appraisal\endcsname{0.96}
\expandafter\def\csname cvlo@g2.TPR_default|aware_tol9|OP24_rand3|appraisal\endcsname{93.6}
\expandafter\def\csname cvhi@g2.TPR_default|aware_tol9|OP24_rand3|appraisal\endcsname{98.0}
\expandafter\def\csname cvn@g2.TPR_default|aware_tol9|OP24_rand3|appraisal\endcsname{288}
\expandafter\def\csname cvd@g2.TPR_default|aware_tol9|OP24_rand3|appraisal\endcsname{300}
\expandafter\def\csname cv@g2.TPR_default|aware_tol9|OP24|appraisal\endcsname{0.99}
\expandafter\def\csname cvlo@g2.TPR_default|aware_tol9|OP24|appraisal\endcsname{97.7}
\expandafter\def\csname cvhi@g2.TPR_default|aware_tol9|OP24|appraisal\endcsname{100.0}
\expandafter\def\csname cvn@g2.TPR_default|aware_tol9|OP24|appraisal\endcsname{297}
\expandafter\def\csname cvd@g2.TPR_default|aware_tol9|OP24|appraisal\endcsname{300}
\expandafter\def\csname cv@g2.TPR_default|aware_tol9|P1_gil3|appraisal\endcsname{0.303}
\expandafter\def\csname cvlo@g2.TPR_default|aware_tol9|P1_gil3|appraisal\endcsname{25.1}
\expandafter\def\csname cvhi@g2.TPR_default|aware_tol9|P1_gil3|appraisal\endcsname{35.7}
\expandafter\def\csname cvn@g2.TPR_default|aware_tol9|P1_gil3|appraisal\endcsname{91}
\expandafter\def\csname cvd@g2.TPR_default|aware_tol9|P1_gil3|appraisal\endcsname{300}
\expandafter\def\csname cv@g2.TPR_default|aware_tol9|P1_rand3|appraisal\endcsname{0.303}
\expandafter\def\csname cvlo@g2.TPR_default|aware_tol9|P1_rand3|appraisal\endcsname{25.2}
\expandafter\def\csname cvhi@g2.TPR_default|aware_tol9|P1_rand3|appraisal\endcsname{36.0}
\expandafter\def\csname cvn@g2.TPR_default|aware_tol9|P1_rand3|appraisal\endcsname{91}
\expandafter\def\csname cvd@g2.TPR_default|aware_tol9|P1_rand3|appraisal\endcsname{300}
\expandafter\def\csname cv@g2.TPR_default|aware_tol9|P2_jbm10|appraisal\endcsname{0.18}
\expandafter\def\csname cvlo@g2.TPR_default|aware_tol9|P2_jbm10|appraisal\endcsname{13.2}
\expandafter\def\csname cvhi@g2.TPR_default|aware_tol9|P2_jbm10|appraisal\endcsname{22.9}
\expandafter\def\csname cvn@g2.TPR_default|aware_tol9|P2_jbm10|appraisal\endcsname{54}
\expandafter\def\csname cvd@g2.TPR_default|aware_tol9|P2_jbm10|appraisal\endcsname{300}
\expandafter\def\csname cv@g2.TPR_default|aware_tol9|P2_jbm5|appraisal\endcsname{0.203}
\expandafter\def\csname cvlo@g2.TPR_default|aware_tol9|P2_jbm5|appraisal\endcsname{15.3}
\expandafter\def\csname cvhi@g2.TPR_default|aware_tol9|P2_jbm5|appraisal\endcsname{25.3}
\expandafter\def\csname cvn@g2.TPR_default|aware_tol9|P2_jbm5|appraisal\endcsname{61}
\expandafter\def\csname cvd@g2.TPR_default|aware_tol9|P2_jbm5|appraisal\endcsname{300}
\expandafter\def\csname cv@g2.TPR_default|aware_tol9|P3_gil3|appraisal\endcsname{0.273}
\expandafter\def\csname cvlo@g2.TPR_default|aware_tol9|P3_gil3|appraisal\endcsname{21.8}
\expandafter\def\csname cvhi@g2.TPR_default|aware_tol9|P3_gil3|appraisal\endcsname{32.8}
\expandafter\def\csname cvn@g2.TPR_default|aware_tol9|P3_gil3|appraisal\endcsname{82}
\expandafter\def\csname cvd@g2.TPR_default|aware_tol9|P3_gil3|appraisal\endcsname{300}
\expandafter\def\csname cv@g2.TPR_default|aware_tol9|P3_rand3|appraisal\endcsname{0.253}
\expandafter\def\csname cvlo@g2.TPR_default|aware_tol9|P3_rand3|appraisal\endcsname{19.7}
\expandafter\def\csname cvhi@g2.TPR_default|aware_tol9|P3_rand3|appraisal\endcsname{31.0}
\expandafter\def\csname cvn@g2.TPR_default|aware_tol9|P3_rand3|appraisal\endcsname{76}
\expandafter\def\csname cvd@g2.TPR_default|aware_tol9|P3_rand3|appraisal\endcsname{300}
\expandafter\def\csname cv@g2.TPR_default|aware_tol9|WB660|appraisal\endcsname{0.02}
\expandafter\def\csname cvlo@g2.TPR_default|aware_tol9|WB660|appraisal\endcsname{0.7}
\expandafter\def\csname cvhi@g2.TPR_default|aware_tol9|WB660|appraisal\endcsname{3.7}
\expandafter\def\csname cvn@g2.TPR_default|aware_tol9|WB660|appraisal\endcsname{6}
\expandafter\def\csname cvd@g2.TPR_default|aware_tol9|WB660|appraisal\endcsname{300}
\expandafter\def\csname cv@g2.TPR_default|aware_tol9|WB885|appraisal\endcsname{0.0667}
\expandafter\def\csname cvlo@g2.TPR_default|aware_tol9|WB885|appraisal\endcsname{3.9}
\expandafter\def\csname cvhi@g2.TPR_default|aware_tol9|WB885|appraisal\endcsname{9.8}
\expandafter\def\csname cvn@g2.TPR_default|aware_tol9|WB885|appraisal\endcsname{20}
\expandafter\def\csname cvd@g2.TPR_default|aware_tol9|WB885|appraisal\endcsname{300}
\expandafter\def\csname cv@g2.TPR_default|aware|AP_g722_WB1265|appraisal\endcsname{0.807}
\expandafter\def\csname cvlo@g2.TPR_default|aware|AP_g722_WB1265|appraisal\endcsname{76.3}
\expandafter\def\csname cvhi@g2.TPR_default|aware|AP_g722_WB1265|appraisal\endcsname{84.9}
\expandafter\def\csname cvn@g2.TPR_default|aware|AP_g722_WB1265|appraisal\endcsname{242}
\expandafter\def\csname cvd@g2.TPR_default|aware|AP_g722_WB1265|appraisal\endcsname{300}
\expandafter\def\csname cv@g2.TPR_default|aware|AP_opus16|appraisal\endcsname{0.99}
\expandafter\def\csname cvlo@g2.TPR_default|aware|AP_opus16|appraisal\endcsname{97.7}
\expandafter\def\csname cvhi@g2.TPR_default|aware|AP_opus16|appraisal\endcsname{100.0}
\expandafter\def\csname cvn@g2.TPR_default|aware|AP_opus16|appraisal\endcsname{297}
\expandafter\def\csname cvd@g2.TPR_default|aware|AP_opus16|appraisal\endcsname{300}
\expandafter\def\csname cv@g2.TPR_default|aware|AP_ulaw_G729|appraisal\endcsname{0.09}
\expandafter\def\csname cvlo@g2.TPR_default|aware|AP_ulaw_G729|appraisal\endcsname{5.3}
\expandafter\def\csname cvhi@g2.TPR_default|aware|AP_ulaw_G729|appraisal\endcsname{13.2}
\expandafter\def\csname cvn@g2.TPR_default|aware|AP_ulaw_G729|appraisal\endcsname{27}
\expandafter\def\csname cvd@g2.TPR_default|aware|AP_ulaw_G729|appraisal\endcsname{300}
\expandafter\def\csname cv@g2.TPR_default|aware|AP_ulaw_NB122|appraisal\endcsname{0.747}
\expandafter\def\csname cvlo@g2.TPR_default|aware|AP_ulaw_NB122|appraisal\endcsname{68.9}
\expandafter\def\csname cvhi@g2.TPR_default|aware|AP_ulaw_NB122|appraisal\endcsname{79.9}
\expandafter\def\csname cvn@g2.TPR_default|aware|AP_ulaw_NB122|appraisal\endcsname{224}
\expandafter\def\csname cvd@g2.TPR_default|aware|AP_ulaw_NB122|appraisal\endcsname{300}
\expandafter\def\csname cv@g2.TPR_default|aware|AP_ulaw_WB1265|appraisal\endcsname{0.847}
\expandafter\def\csname cvlo@g2.TPR_default|aware|AP_ulaw_WB1265|appraisal\endcsname{80.0}
\expandafter\def\csname cvhi@g2.TPR_default|aware|AP_ulaw_WB1265|appraisal\endcsname{88.9}
\expandafter\def\csname cvn@g2.TPR_default|aware|AP_ulaw_WB1265|appraisal\endcsname{254}
\expandafter\def\csname cvd@g2.TPR_default|aware|AP_ulaw_WB1265|appraisal\endcsname{300}
\expandafter\def\csname cv@g2.TPR_default|aware|CA_jbm10|appraisal\endcsname{0.187}
\expandafter\def\csname cvlo@g2.TPR_default|aware|CA_jbm10|appraisal\endcsname{14.0}
\expandafter\def\csname cvhi@g2.TPR_default|aware|CA_jbm10|appraisal\endcsname{23.5}
\expandafter\def\csname cvn@g2.TPR_default|aware|CA_jbm10|appraisal\endcsname{56}
\expandafter\def\csname cvd@g2.TPR_default|aware|CA_jbm10|appraisal\endcsname{300}
\expandafter\def\csname cv@g2.TPR_default|aware|CA_jbm5|appraisal\endcsname{0.203}
\expandafter\def\csname cvlo@g2.TPR_default|aware|CA_jbm5|appraisal\endcsname{15.8}
\expandafter\def\csname cvhi@g2.TPR_default|aware|CA_jbm5|appraisal\endcsname{25.1}
\expandafter\def\csname cvn@g2.TPR_default|aware|CA_jbm5|appraisal\endcsname{61}
\expandafter\def\csname cvd@g2.TPR_default|aware|CA_jbm5|appraisal\endcsname{300}
\expandafter\def\csname cv@g2.TPR_default|aware|EVS_CA132|appraisal\endcsname{0.343}
\expandafter\def\csname cvlo@g2.TPR_default|aware|EVS_CA132|appraisal\endcsname{28.8}
\expandafter\def\csname cvhi@g2.TPR_default|aware|EVS_CA132|appraisal\endcsname{39.9}
\expandafter\def\csname cvn@g2.TPR_default|aware|EVS_CA132|appraisal\endcsname{103}
\expandafter\def\csname cvd@g2.TPR_default|aware|EVS_CA132|appraisal\endcsname{300}
\expandafter\def\csname cv@g2.TPR_default|aware|EVS_IO1265|appraisal\endcsname{0.87}
\expandafter\def\csname cvlo@g2.TPR_default|aware|EVS_IO1265|appraisal\endcsname{83.1}
\expandafter\def\csname cvhi@g2.TPR_default|aware|EVS_IO1265|appraisal\endcsname{90.7}
\expandafter\def\csname cvn@g2.TPR_default|aware|EVS_IO1265|appraisal\endcsname{261}
\expandafter\def\csname cvd@g2.TPR_default|aware|EVS_IO1265|appraisal\endcsname{300}
\expandafter\def\csname cv@g2.TPR_default|aware|EVS_SWB132|appraisal\endcsname{0.753}
\expandafter\def\csname cvlo@g2.TPR_default|aware|EVS_SWB132|appraisal\endcsname{69.4}
\expandafter\def\csname cvhi@g2.TPR_default|aware|EVS_SWB132|appraisal\endcsname{81.3}
\expandafter\def\csname cvn@g2.TPR_default|aware|EVS_SWB132|appraisal\endcsname{226}
\expandafter\def\csname cvd@g2.TPR_default|aware|EVS_SWB132|appraisal\endcsname{300}
\expandafter\def\csname cv@g2.TPR_default|aware|EVS_SWB244|appraisal\endcsname{0.997}
\expandafter\def\csname cvlo@g2.TPR_default|aware|EVS_SWB244|appraisal\endcsname{99.0}
\expandafter\def\csname cvhi@g2.TPR_default|aware|EVS_SWB244|appraisal\endcsname{100.0}
\expandafter\def\csname cvn@g2.TPR_default|aware|EVS_SWB244|appraisal\endcsname{299}
\expandafter\def\csname cvd@g2.TPR_default|aware|EVS_SWB244|appraisal\endcsname{300}
\expandafter\def\csname cv@g2.TPR_default|aware|G729_gil3|appraisal\endcsname{0.0567}
\expandafter\def\csname cvlo@g2.TPR_default|aware|G729_gil3|appraisal\endcsname{3.0}
\expandafter\def\csname cvhi@g2.TPR_default|aware|G729_gil3|appraisal\endcsname{8.5}
\expandafter\def\csname cvn@g2.TPR_default|aware|G729_gil3|appraisal\endcsname{17}
\expandafter\def\csname cvd@g2.TPR_default|aware|G729_gil3|appraisal\endcsname{300}
\expandafter\def\csname cv@g2.TPR_default|aware|G729_rand3|appraisal\endcsname{0.06}
\expandafter\def\csname cvlo@g2.TPR_default|aware|G729_rand3|appraisal\endcsname{3.4}
\expandafter\def\csname cvhi@g2.TPR_default|aware|G729_rand3|appraisal\endcsname{8.9}
\expandafter\def\csname cvn@g2.TPR_default|aware|G729_rand3|appraisal\endcsname{18}
\expandafter\def\csname cvd@g2.TPR_default|aware|G729_rand3|appraisal\endcsname{300}
\expandafter\def\csname cv@g2.TPR_default|aware|G729|appraisal\endcsname{0.1}
\expandafter\def\csname cvlo@g2.TPR_default|aware|G729|appraisal\endcsname{6.4}
\expandafter\def\csname cvhi@g2.TPR_default|aware|G729|appraisal\endcsname{13.6}
\expandafter\def\csname cvn@g2.TPR_default|aware|G729|appraisal\endcsname{30}
\expandafter\def\csname cvd@g2.TPR_default|aware|G729|appraisal\endcsname{300}
\expandafter\def\csname cv@g2.TPR_default|aware|NB475|appraisal\endcsname{0.0067}
\expandafter\def\csname cvlo@g2.TPR_default|aware|NB475|appraisal\endcsname{0.0}
\expandafter\def\csname cvhi@g2.TPR_default|aware|NB475|appraisal\endcsname{1.7}
\expandafter\def\csname cvn@g2.TPR_default|aware|NB475|appraisal\endcsname{2}
\expandafter\def\csname cvd@g2.TPR_default|aware|NB475|appraisal\endcsname{300}
\expandafter\def\csname cv@g2.TPR_default|aware|NB59|appraisal\endcsname{0.03}
\expandafter\def\csname cvlo@g2.TPR_default|aware|NB59|appraisal\endcsname{1.0}
\expandafter\def\csname cvhi@g2.TPR_default|aware|NB59|appraisal\endcsname{5.3}
\expandafter\def\csname cvn@g2.TPR_default|aware|NB59|appraisal\endcsname{9}
\expandafter\def\csname cvd@g2.TPR_default|aware|NB59|appraisal\endcsname{300}
\expandafter\def\csname cv@g2.TPR_default|aware|NB74|appraisal\endcsname{0.143}
\expandafter\def\csname cvlo@g2.TPR_default|aware|NB74|appraisal\endcsname{9.8}
\expandafter\def\csname cvhi@g2.TPR_default|aware|NB74|appraisal\endcsname{19.1}
\expandafter\def\csname cvn@g2.TPR_default|aware|NB74|appraisal\endcsname{43}
\expandafter\def\csname cvd@g2.TPR_default|aware|NB74|appraisal\endcsname{300}
\expandafter\def\csname cv@g2.TPR_default|aware|OP24_rand3_fec|appraisal\endcsname{0.987}
\expandafter\def\csname cvlo@g2.TPR_default|aware|OP24_rand3_fec|appraisal\endcsname{97.3}
\expandafter\def\csname cvhi@g2.TPR_default|aware|OP24_rand3_fec|appraisal\endcsname{99.7}
\expandafter\def\csname cvn@g2.TPR_default|aware|OP24_rand3_fec|appraisal\endcsname{296}
\expandafter\def\csname cvd@g2.TPR_default|aware|OP24_rand3_fec|appraisal\endcsname{300}
\expandafter\def\csname cv@g2.TPR_default|aware|OP24_rand3|appraisal\endcsname{0.993}
\expandafter\def\csname cvlo@g2.TPR_default|aware|OP24_rand3|appraisal\endcsname{98.3}
\expandafter\def\csname cvhi@g2.TPR_default|aware|OP24_rand3|appraisal\endcsname{100.0}
\expandafter\def\csname cvn@g2.TPR_default|aware|OP24_rand3|appraisal\endcsname{298}
\expandafter\def\csname cvd@g2.TPR_default|aware|OP24_rand3|appraisal\endcsname{300}
\expandafter\def\csname cv@g2.TPR_default|aware|OP24|appraisal\endcsname{1}
\expandafter\def\csname cvlo@g2.TPR_default|aware|OP24|appraisal\endcsname{100.0}
\expandafter\def\csname cvhi@g2.TPR_default|aware|OP24|appraisal\endcsname{100.0}
\expandafter\def\csname cvn@g2.TPR_default|aware|OP24|appraisal\endcsname{300}
\expandafter\def\csname cvd@g2.TPR_default|aware|OP24|appraisal\endcsname{300}
\expandafter\def\csname cv@g2.TPR_default|aware|P1_gil3|appraisal\endcsname{0.78}
\expandafter\def\csname cvlo@g2.TPR_default|aware|P1_gil3|appraisal\endcsname{73.2}
\expandafter\def\csname cvhi@g2.TPR_default|aware|P1_gil3|appraisal\endcsname{82.9}
\expandafter\def\csname cvn@g2.TPR_default|aware|P1_gil3|appraisal\endcsname{234}
\expandafter\def\csname cvd@g2.TPR_default|aware|P1_gil3|appraisal\endcsname{300}
\expandafter\def\csname cv@g2.TPR_default|aware|P1_rand3|appraisal\endcsname{0.76}
\expandafter\def\csname cvlo@g2.TPR_default|aware|P1_rand3|appraisal\endcsname{71.1}
\expandafter\def\csname cvhi@g2.TPR_default|aware|P1_rand3|appraisal\endcsname{80.9}
\expandafter\def\csname cvn@g2.TPR_default|aware|P1_rand3|appraisal\endcsname{228}
\expandafter\def\csname cvd@g2.TPR_default|aware|P1_rand3|appraisal\endcsname{300}
\expandafter\def\csname cv@g2.TPR_default|aware|P2_jbm10|appraisal\endcsname{0.533}
\expandafter\def\csname cvlo@g2.TPR_default|aware|P2_jbm10|appraisal\endcsname{46.1}
\expandafter\def\csname cvhi@g2.TPR_default|aware|P2_jbm10|appraisal\endcsname{60.0}
\expandafter\def\csname cvn@g2.TPR_default|aware|P2_jbm10|appraisal\endcsname{160}
\expandafter\def\csname cvd@g2.TPR_default|aware|P2_jbm10|appraisal\endcsname{300}
\expandafter\def\csname cv@g2.TPR_default|aware|P2_jbm5|appraisal\endcsname{0.59}
\expandafter\def\csname cvlo@g2.TPR_default|aware|P2_jbm5|appraisal\endcsname{52.8}
\expandafter\def\csname cvhi@g2.TPR_default|aware|P2_jbm5|appraisal\endcsname{65.0}
\expandafter\def\csname cvn@g2.TPR_default|aware|P2_jbm5|appraisal\endcsname{177}
\expandafter\def\csname cvd@g2.TPR_default|aware|P2_jbm5|appraisal\endcsname{300}
\expandafter\def\csname cv@g2.TPR_default|aware|P3_gil3|appraisal\endcsname{0.697}
\expandafter\def\csname cvlo@g2.TPR_default|aware|P3_gil3|appraisal\endcsname{63.5}
\expandafter\def\csname cvhi@g2.TPR_default|aware|P3_gil3|appraisal\endcsname{75.5}
\expandafter\def\csname cvn@g2.TPR_default|aware|P3_gil3|appraisal\endcsname{209}
\expandafter\def\csname cvd@g2.TPR_default|aware|P3_gil3|appraisal\endcsname{300}
\expandafter\def\csname cv@g2.TPR_default|aware|P3_rand3|appraisal\endcsname{0.68}
\expandafter\def\csname cvlo@g2.TPR_default|aware|P3_rand3|appraisal\endcsname{62.1}
\expandafter\def\csname cvhi@g2.TPR_default|aware|P3_rand3|appraisal\endcsname{73.9}
\expandafter\def\csname cvn@g2.TPR_default|aware|P3_rand3|appraisal\endcsname{204}
\expandafter\def\csname cvd@g2.TPR_default|aware|P3_rand3|appraisal\endcsname{300}
\expandafter\def\csname cv@g2.TPR_default|aware|WB660|appraisal\endcsname{0.0433}
\expandafter\def\csname cvlo@g2.TPR_default|aware|WB660|appraisal\endcsname{2.0}
\expandafter\def\csname cvhi@g2.TPR_default|aware|WB660|appraisal\endcsname{7.3}
\expandafter\def\csname cvn@g2.TPR_default|aware|WB660|appraisal\endcsname{13}
\expandafter\def\csname cvd@g2.TPR_default|aware|WB660|appraisal\endcsname{300}
\expandafter\def\csname cv@g2.TPR_default|aware|WB885|appraisal\endcsname{0.303}
\expandafter\def\csname cvlo@g2.TPR_default|aware|WB885|appraisal\endcsname{24.4}
\expandafter\def\csname cvhi@g2.TPR_default|aware|WB885|appraisal\endcsname{36.4}
\expandafter\def\csname cvn@g2.TPR_default|aware|WB885|appraisal\endcsname{91}
\expandafter\def\csname cvd@g2.TPR_default|aware|WB885|appraisal\endcsname{300}
\expandafter\def\csname cv@g2.TPR_default|craw|AP_g722_WB1265|appraisal\endcsname{1}
\expandafter\def\csname cvlo@g2.TPR_default|craw|AP_g722_WB1265|appraisal\endcsname{100.0}
\expandafter\def\csname cvhi@g2.TPR_default|craw|AP_g722_WB1265|appraisal\endcsname{100.0}
\expandafter\def\csname cvn@g2.TPR_default|craw|AP_g722_WB1265|appraisal\endcsname{300}
\expandafter\def\csname cvd@g2.TPR_default|craw|AP_g722_WB1265|appraisal\endcsname{300}
\expandafter\def\csname cv@g2.TPR_default|craw|AP_opus16|appraisal\endcsname{1}
\expandafter\def\csname cvlo@g2.TPR_default|craw|AP_opus16|appraisal\endcsname{100.0}
\expandafter\def\csname cvhi@g2.TPR_default|craw|AP_opus16|appraisal\endcsname{100.0}
\expandafter\def\csname cvn@g2.TPR_default|craw|AP_opus16|appraisal\endcsname{300}
\expandafter\def\csname cvd@g2.TPR_default|craw|AP_opus16|appraisal\endcsname{300}
\expandafter\def\csname cv@g2.TPR_default|craw|AP_ulaw_G729|appraisal\endcsname{0.963}
\expandafter\def\csname cvlo@g2.TPR_default|craw|AP_ulaw_G729|appraisal\endcsname{93.7}
\expandafter\def\csname cvhi@g2.TPR_default|craw|AP_ulaw_G729|appraisal\endcsname{98.3}
\expandafter\def\csname cvn@g2.TPR_default|craw|AP_ulaw_G729|appraisal\endcsname{289}
\expandafter\def\csname cvd@g2.TPR_default|craw|AP_ulaw_G729|appraisal\endcsname{300}
\expandafter\def\csname cv@g2.TPR_default|craw|AP_ulaw_NB122|appraisal\endcsname{1}
\expandafter\def\csname cvlo@g2.TPR_default|craw|AP_ulaw_NB122|appraisal\endcsname{100.0}
\expandafter\def\csname cvhi@g2.TPR_default|craw|AP_ulaw_NB122|appraisal\endcsname{100.0}
\expandafter\def\csname cvn@g2.TPR_default|craw|AP_ulaw_NB122|appraisal\endcsname{300}
\expandafter\def\csname cvd@g2.TPR_default|craw|AP_ulaw_NB122|appraisal\endcsname{300}
\expandafter\def\csname cv@g2.TPR_default|craw|AP_ulaw_WB1265|appraisal\endcsname{0.993}
\expandafter\def\csname cvlo@g2.TPR_default|craw|AP_ulaw_WB1265|appraisal\endcsname{98.3}
\expandafter\def\csname cvhi@g2.TPR_default|craw|AP_ulaw_WB1265|appraisal\endcsname{100.0}
\expandafter\def\csname cvn@g2.TPR_default|craw|AP_ulaw_WB1265|appraisal\endcsname{298}
\expandafter\def\csname cvd@g2.TPR_default|craw|AP_ulaw_WB1265|appraisal\endcsname{300}
\expandafter\def\csname cv@g2.TPR_default|craw|CA_jbm10|appraisal\endcsname{0.997}
\expandafter\def\csname cvlo@g2.TPR_default|craw|CA_jbm10|appraisal\endcsname{99.0}
\expandafter\def\csname cvhi@g2.TPR_default|craw|CA_jbm10|appraisal\endcsname{100.0}
\expandafter\def\csname cvn@g2.TPR_default|craw|CA_jbm10|appraisal\endcsname{299}
\expandafter\def\csname cvd@g2.TPR_default|craw|CA_jbm10|appraisal\endcsname{300}
\expandafter\def\csname cv@g2.TPR_default|craw|CA_jbm5|appraisal\endcsname{1}
\expandafter\def\csname cvlo@g2.TPR_default|craw|CA_jbm5|appraisal\endcsname{100.0}
\expandafter\def\csname cvhi@g2.TPR_default|craw|CA_jbm5|appraisal\endcsname{100.0}
\expandafter\def\csname cvn@g2.TPR_default|craw|CA_jbm5|appraisal\endcsname{300}
\expandafter\def\csname cvd@g2.TPR_default|craw|CA_jbm5|appraisal\endcsname{300}
\expandafter\def\csname cv@g2.TPR_default|craw|EVS_CA132|appraisal\endcsname{1}
\expandafter\def\csname cvlo@g2.TPR_default|craw|EVS_CA132|appraisal\endcsname{100.0}
\expandafter\def\csname cvhi@g2.TPR_default|craw|EVS_CA132|appraisal\endcsname{100.0}
\expandafter\def\csname cvn@g2.TPR_default|craw|EVS_CA132|appraisal\endcsname{300}
\expandafter\def\csname cvd@g2.TPR_default|craw|EVS_CA132|appraisal\endcsname{300}
\expandafter\def\csname cv@g2.TPR_default|craw|EVS_IO1265|appraisal\endcsname{1}
\expandafter\def\csname cvlo@g2.TPR_default|craw|EVS_IO1265|appraisal\endcsname{100.0}
\expandafter\def\csname cvhi@g2.TPR_default|craw|EVS_IO1265|appraisal\endcsname{100.0}
\expandafter\def\csname cvn@g2.TPR_default|craw|EVS_IO1265|appraisal\endcsname{300}
\expandafter\def\csname cvd@g2.TPR_default|craw|EVS_IO1265|appraisal\endcsname{300}
\expandafter\def\csname cv@g2.TPR_default|craw|EVS_SWB132|appraisal\endcsname{1}
\expandafter\def\csname cvlo@g2.TPR_default|craw|EVS_SWB132|appraisal\endcsname{100.0}
\expandafter\def\csname cvhi@g2.TPR_default|craw|EVS_SWB132|appraisal\endcsname{100.0}
\expandafter\def\csname cvn@g2.TPR_default|craw|EVS_SWB132|appraisal\endcsname{300}
\expandafter\def\csname cvd@g2.TPR_default|craw|EVS_SWB132|appraisal\endcsname{300}
\expandafter\def\csname cv@g2.TPR_default|craw|EVS_SWB244|appraisal\endcsname{1}
\expandafter\def\csname cvlo@g2.TPR_default|craw|EVS_SWB244|appraisal\endcsname{100.0}
\expandafter\def\csname cvhi@g2.TPR_default|craw|EVS_SWB244|appraisal\endcsname{100.0}
\expandafter\def\csname cvn@g2.TPR_default|craw|EVS_SWB244|appraisal\endcsname{300}
\expandafter\def\csname cvd@g2.TPR_default|craw|EVS_SWB244|appraisal\endcsname{300}
\expandafter\def\csname cv@g2.TPR_default|craw|G729_gil3|appraisal\endcsname{0.96}
\expandafter\def\csname cvlo@g2.TPR_default|craw|G729_gil3|appraisal\endcsname{93.2}
\expandafter\def\csname cvhi@g2.TPR_default|craw|G729_gil3|appraisal\endcsname{98.3}
\expandafter\def\csname cvn@g2.TPR_default|craw|G729_gil3|appraisal\endcsname{288}
\expandafter\def\csname cvd@g2.TPR_default|craw|G729_gil3|appraisal\endcsname{300}
\expandafter\def\csname cv@g2.TPR_default|craw|G729_rand3|appraisal\endcsname{0.937}
\expandafter\def\csname cvlo@g2.TPR_default|craw|G729_rand3|appraisal\endcsname{90.5}
\expandafter\def\csname cvhi@g2.TPR_default|craw|G729_rand3|appraisal\endcsname{96.6}
\expandafter\def\csname cvn@g2.TPR_default|craw|G729_rand3|appraisal\endcsname{281}
\expandafter\def\csname cvd@g2.TPR_default|craw|G729_rand3|appraisal\endcsname{300}
\expandafter\def\csname cv@g2.TPR_default|craw|G729|appraisal\endcsname{0.967}
\expandafter\def\csname cvlo@g2.TPR_default|craw|G729|appraisal\endcsname{94.0}
\expandafter\def\csname cvhi@g2.TPR_default|craw|G729|appraisal\endcsname{98.7}
\expandafter\def\csname cvn@g2.TPR_default|craw|G729|appraisal\endcsname{290}
\expandafter\def\csname cvd@g2.TPR_default|craw|G729|appraisal\endcsname{300}
\expandafter\def\csname cv@g2.TPR_default|craw|NB475|appraisal\endcsname{0.753}
\expandafter\def\csname cvlo@g2.TPR_default|craw|NB475|appraisal\endcsname{68.8}
\expandafter\def\csname cvhi@g2.TPR_default|craw|NB475|appraisal\endcsname{81.6}
\expandafter\def\csname cvn@g2.TPR_default|craw|NB475|appraisal\endcsname{226}
\expandafter\def\csname cvd@g2.TPR_default|craw|NB475|appraisal\endcsname{300}
\expandafter\def\csname cv@g2.TPR_default|craw|NB59|appraisal\endcsname{0.873}
\expandafter\def\csname cvlo@g2.TPR_default|craw|NB59|appraisal\endcsname{82.4}
\expandafter\def\csname cvhi@g2.TPR_default|craw|NB59|appraisal\endcsname{91.6}
\expandafter\def\csname cvn@g2.TPR_default|craw|NB59|appraisal\endcsname{262}
\expandafter\def\csname cvd@g2.TPR_default|craw|NB59|appraisal\endcsname{300}
\expandafter\def\csname cv@g2.TPR_default|craw|NB74|appraisal\endcsname{0.967}
\expandafter\def\csname cvlo@g2.TPR_default|craw|NB74|appraisal\endcsname{94.0}
\expandafter\def\csname cvhi@g2.TPR_default|craw|NB74|appraisal\endcsname{98.7}
\expandafter\def\csname cvn@g2.TPR_default|craw|NB74|appraisal\endcsname{290}
\expandafter\def\csname cvd@g2.TPR_default|craw|NB74|appraisal\endcsname{300}
\expandafter\def\csname cv@g2.TPR_default|craw|OP24_rand3_fec|appraisal\endcsname{1}
\expandafter\def\csname cvlo@g2.TPR_default|craw|OP24_rand3_fec|appraisal\endcsname{100.0}
\expandafter\def\csname cvhi@g2.TPR_default|craw|OP24_rand3_fec|appraisal\endcsname{100.0}
\expandafter\def\csname cvn@g2.TPR_default|craw|OP24_rand3_fec|appraisal\endcsname{300}
\expandafter\def\csname cvd@g2.TPR_default|craw|OP24_rand3_fec|appraisal\endcsname{300}
\expandafter\def\csname cv@g2.TPR_default|craw|OP24_rand3|appraisal\endcsname{1}
\expandafter\def\csname cvlo@g2.TPR_default|craw|OP24_rand3|appraisal\endcsname{100.0}
\expandafter\def\csname cvhi@g2.TPR_default|craw|OP24_rand3|appraisal\endcsname{100.0}
\expandafter\def\csname cvn@g2.TPR_default|craw|OP24_rand3|appraisal\endcsname{300}
\expandafter\def\csname cvd@g2.TPR_default|craw|OP24_rand3|appraisal\endcsname{300}
\expandafter\def\csname cv@g2.TPR_default|craw|OP24|appraisal\endcsname{1}
\expandafter\def\csname cvlo@g2.TPR_default|craw|OP24|appraisal\endcsname{100.0}
\expandafter\def\csname cvhi@g2.TPR_default|craw|OP24|appraisal\endcsname{100.0}
\expandafter\def\csname cvn@g2.TPR_default|craw|OP24|appraisal\endcsname{300}
\expandafter\def\csname cvd@g2.TPR_default|craw|OP24|appraisal\endcsname{300}
\expandafter\def\csname cv@g2.TPR_default|craw|P1_gil3|appraisal\endcsname{1}
\expandafter\def\csname cvlo@g2.TPR_default|craw|P1_gil3|appraisal\endcsname{100.0}
\expandafter\def\csname cvhi@g2.TPR_default|craw|P1_gil3|appraisal\endcsname{100.0}
\expandafter\def\csname cvn@g2.TPR_default|craw|P1_gil3|appraisal\endcsname{300}
\expandafter\def\csname cvd@g2.TPR_default|craw|P1_gil3|appraisal\endcsname{300}
\expandafter\def\csname cv@g2.TPR_default|craw|P1_rand3|appraisal\endcsname{1}
\expandafter\def\csname cvlo@g2.TPR_default|craw|P1_rand3|appraisal\endcsname{100.0}
\expandafter\def\csname cvhi@g2.TPR_default|craw|P1_rand3|appraisal\endcsname{100.0}
\expandafter\def\csname cvn@g2.TPR_default|craw|P1_rand3|appraisal\endcsname{300}
\expandafter\def\csname cvd@g2.TPR_default|craw|P1_rand3|appraisal\endcsname{300}
\expandafter\def\csname cv@g2.TPR_default|craw|P2_jbm10|appraisal\endcsname{0.997}
\expandafter\def\csname cvlo@g2.TPR_default|craw|P2_jbm10|appraisal\endcsname{99.0}
\expandafter\def\csname cvhi@g2.TPR_default|craw|P2_jbm10|appraisal\endcsname{100.0}
\expandafter\def\csname cvn@g2.TPR_default|craw|P2_jbm10|appraisal\endcsname{299}
\expandafter\def\csname cvd@g2.TPR_default|craw|P2_jbm10|appraisal\endcsname{300}
\expandafter\def\csname cv@g2.TPR_default|craw|P2_jbm5|appraisal\endcsname{1}
\expandafter\def\csname cvlo@g2.TPR_default|craw|P2_jbm5|appraisal\endcsname{100.0}
\expandafter\def\csname cvhi@g2.TPR_default|craw|P2_jbm5|appraisal\endcsname{100.0}
\expandafter\def\csname cvn@g2.TPR_default|craw|P2_jbm5|appraisal\endcsname{300}
\expandafter\def\csname cvd@g2.TPR_default|craw|P2_jbm5|appraisal\endcsname{300}
\expandafter\def\csname cv@g2.TPR_default|craw|P3_gil3|appraisal\endcsname{0.99}
\expandafter\def\csname cvlo@g2.TPR_default|craw|P3_gil3|appraisal\endcsname{97.7}
\expandafter\def\csname cvhi@g2.TPR_default|craw|P3_gil3|appraisal\endcsname{100.0}
\expandafter\def\csname cvn@g2.TPR_default|craw|P3_gil3|appraisal\endcsname{297}
\expandafter\def\csname cvd@g2.TPR_default|craw|P3_gil3|appraisal\endcsname{300}
\expandafter\def\csname cv@g2.TPR_default|craw|P3_rand3|appraisal\endcsname{0.99}
\expandafter\def\csname cvlo@g2.TPR_default|craw|P3_rand3|appraisal\endcsname{97.7}
\expandafter\def\csname cvhi@g2.TPR_default|craw|P3_rand3|appraisal\endcsname{100.0}
\expandafter\def\csname cvn@g2.TPR_default|craw|P3_rand3|appraisal\endcsname{297}
\expandafter\def\csname cvd@g2.TPR_default|craw|P3_rand3|appraisal\endcsname{300}
\expandafter\def\csname cv@g2.TPR_default|craw|WB660|appraisal\endcsname{0.983}
\expandafter\def\csname cvlo@g2.TPR_default|craw|WB660|appraisal\endcsname{96.7}
\expandafter\def\csname cvhi@g2.TPR_default|craw|WB660|appraisal\endcsname{99.7}
\expandafter\def\csname cvn@g2.TPR_default|craw|WB660|appraisal\endcsname{295}
\expandafter\def\csname cvd@g2.TPR_default|craw|WB660|appraisal\endcsname{300}
\expandafter\def\csname cv@g2.TPR_default|craw|WB885|appraisal\endcsname{0.997}
\expandafter\def\csname cvlo@g2.TPR_default|craw|WB885|appraisal\endcsname{99.0}
\expandafter\def\csname cvhi@g2.TPR_default|craw|WB885|appraisal\endcsname{100.0}
\expandafter\def\csname cvn@g2.TPR_default|craw|WB885|appraisal\endcsname{299}
\expandafter\def\csname cvd@g2.TPR_default|craw|WB885|appraisal\endcsname{300}
\expandafter\def\csname cv@g2.TPR_default|perth|AP_g722_WB1265|appraisal\endcsname{0.957}
\expandafter\def\csname cvlo@g2.TPR_default|perth|AP_g722_WB1265|appraisal\endcsname{92.5}
\expandafter\def\csname cvhi@g2.TPR_default|perth|AP_g722_WB1265|appraisal\endcsname{98.3}
\expandafter\def\csname cvn@g2.TPR_default|perth|AP_g722_WB1265|appraisal\endcsname{287}
\expandafter\def\csname cvd@g2.TPR_default|perth|AP_g722_WB1265|appraisal\endcsname{300}
\expandafter\def\csname cv@g2.TPR_default|perth|AP_opus16|appraisal\endcsname{0.993}
\expandafter\def\csname cvlo@g2.TPR_default|perth|AP_opus16|appraisal\endcsname{98.3}
\expandafter\def\csname cvhi@g2.TPR_default|perth|AP_opus16|appraisal\endcsname{100.0}
\expandafter\def\csname cvn@g2.TPR_default|perth|AP_opus16|appraisal\endcsname{298}
\expandafter\def\csname cvd@g2.TPR_default|perth|AP_opus16|appraisal\endcsname{300}
\expandafter\def\csname cv@g2.TPR_default|perth|AP_ulaw_G729|appraisal\endcsname{0.857}
\expandafter\def\csname cvlo@g2.TPR_default|perth|AP_ulaw_G729|appraisal\endcsname{79.6}
\expandafter\def\csname cvhi@g2.TPR_default|perth|AP_ulaw_G729|appraisal\endcsname{90.8}
\expandafter\def\csname cvn@g2.TPR_default|perth|AP_ulaw_G729|appraisal\endcsname{257}
\expandafter\def\csname cvd@g2.TPR_default|perth|AP_ulaw_G729|appraisal\endcsname{300}
\expandafter\def\csname cv@g2.TPR_default|perth|AP_ulaw_NB122|appraisal\endcsname{0.833}
\expandafter\def\csname cvlo@g2.TPR_default|perth|AP_ulaw_NB122|appraisal\endcsname{76.7}
\expandafter\def\csname cvhi@g2.TPR_default|perth|AP_ulaw_NB122|appraisal\endcsname{89.3}
\expandafter\def\csname cvn@g2.TPR_default|perth|AP_ulaw_NB122|appraisal\endcsname{250}
\expandafter\def\csname cvd@g2.TPR_default|perth|AP_ulaw_NB122|appraisal\endcsname{300}
\expandafter\def\csname cv@g2.TPR_default|perth|AP_ulaw_WB1265|appraisal\endcsname{0.95}
\expandafter\def\csname cvlo@g2.TPR_default|perth|AP_ulaw_WB1265|appraisal\endcsname{91.8}
\expandafter\def\csname cvhi@g2.TPR_default|perth|AP_ulaw_WB1265|appraisal\endcsname{97.7}
\expandafter\def\csname cvn@g2.TPR_default|perth|AP_ulaw_WB1265|appraisal\endcsname{285}
\expandafter\def\csname cvd@g2.TPR_default|perth|AP_ulaw_WB1265|appraisal\endcsname{300}
\expandafter\def\csname cv@g2.TPR_default|perth|CA_jbm10|appraisal\endcsname{0.593}
\expandafter\def\csname cvlo@g2.TPR_default|perth|CA_jbm10|appraisal\endcsname{51.8}
\expandafter\def\csname cvhi@g2.TPR_default|perth|CA_jbm10|appraisal\endcsname{66.7}
\expandafter\def\csname cvn@g2.TPR_default|perth|CA_jbm10|appraisal\endcsname{178}
\expandafter\def\csname cvd@g2.TPR_default|perth|CA_jbm10|appraisal\endcsname{300}
\expandafter\def\csname cv@g2.TPR_default|perth|CA_jbm5|appraisal\endcsname{0.617}
\expandafter\def\csname cvlo@g2.TPR_default|perth|CA_jbm5|appraisal\endcsname{53.9}
\expandafter\def\csname cvhi@g2.TPR_default|perth|CA_jbm5|appraisal\endcsname{68.9}
\expandafter\def\csname cvn@g2.TPR_default|perth|CA_jbm5|appraisal\endcsname{185}
\expandafter\def\csname cvd@g2.TPR_default|perth|CA_jbm5|appraisal\endcsname{300}
\expandafter\def\csname cv@g2.TPR_default|perth|EVS_CA132|appraisal\endcsname{0.74}
\expandafter\def\csname cvlo@g2.TPR_default|perth|EVS_CA132|appraisal\endcsname{67.1}
\expandafter\def\csname cvhi@g2.TPR_default|perth|EVS_CA132|appraisal\endcsname{80.1}
\expandafter\def\csname cvn@g2.TPR_default|perth|EVS_CA132|appraisal\endcsname{222}
\expandafter\def\csname cvd@g2.TPR_default|perth|EVS_CA132|appraisal\endcsname{300}
\expandafter\def\csname cv@g2.TPR_default|perth|EVS_IO1265|appraisal\endcsname{0.947}
\expandafter\def\csname cvlo@g2.TPR_default|perth|EVS_IO1265|appraisal\endcsname{91.7}
\expandafter\def\csname cvhi@g2.TPR_default|perth|EVS_IO1265|appraisal\endcsname{97.3}
\expandafter\def\csname cvn@g2.TPR_default|perth|EVS_IO1265|appraisal\endcsname{284}
\expandafter\def\csname cvd@g2.TPR_default|perth|EVS_IO1265|appraisal\endcsname{300}
\expandafter\def\csname cv@g2.TPR_default|perth|EVS_SWB132|appraisal\endcsname{0.91}
\expandafter\def\csname cvlo@g2.TPR_default|perth|EVS_SWB132|appraisal\endcsname{87.4}
\expandafter\def\csname cvhi@g2.TPR_default|perth|EVS_SWB132|appraisal\endcsname{94.4}
\expandafter\def\csname cvn@g2.TPR_default|perth|EVS_SWB132|appraisal\endcsname{273}
\expandafter\def\csname cvd@g2.TPR_default|perth|EVS_SWB132|appraisal\endcsname{300}
\expandafter\def\csname cv@g2.TPR_default|perth|EVS_SWB244|appraisal\endcsname{0.997}
\expandafter\def\csname cvlo@g2.TPR_default|perth|EVS_SWB244|appraisal\endcsname{99.0}
\expandafter\def\csname cvhi@g2.TPR_default|perth|EVS_SWB244|appraisal\endcsname{100.0}
\expandafter\def\csname cvn@g2.TPR_default|perth|EVS_SWB244|appraisal\endcsname{299}
\expandafter\def\csname cvd@g2.TPR_default|perth|EVS_SWB244|appraisal\endcsname{300}
\expandafter\def\csname cv@g2.TPR_default|perth|G729_gil3|appraisal\endcsname{0.823}
\expandafter\def\csname cvlo@g2.TPR_default|perth|G729_gil3|appraisal\endcsname{75.5}
\expandafter\def\csname cvhi@g2.TPR_default|perth|G729_gil3|appraisal\endcsname{88.3}
\expandafter\def\csname cvn@g2.TPR_default|perth|G729_gil3|appraisal\endcsname{247}
\expandafter\def\csname cvd@g2.TPR_default|perth|G729_gil3|appraisal\endcsname{300}
\expandafter\def\csname cv@g2.TPR_default|perth|G729_rand3|appraisal\endcsname{0.81}
\expandafter\def\csname cvlo@g2.TPR_default|perth|G729_rand3|appraisal\endcsname{74.1}
\expandafter\def\csname cvhi@g2.TPR_default|perth|G729_rand3|appraisal\endcsname{87.0}
\expandafter\def\csname cvn@g2.TPR_default|perth|G729_rand3|appraisal\endcsname{243}
\expandafter\def\csname cvd@g2.TPR_default|perth|G729_rand3|appraisal\endcsname{300}
\expandafter\def\csname cv@g2.TPR_default|perth|G729|appraisal\endcsname{0.873}
\expandafter\def\csname cvlo@g2.TPR_default|perth|G729|appraisal\endcsname{82.2}
\expandafter\def\csname cvhi@g2.TPR_default|perth|G729|appraisal\endcsname{92.0}
\expandafter\def\csname cvn@g2.TPR_default|perth|G729|appraisal\endcsname{262}
\expandafter\def\csname cvd@g2.TPR_default|perth|G729|appraisal\endcsname{300}
\expandafter\def\csname cv@g2.TPR_default|perth|NB475|appraisal\endcsname{0.0267}
\expandafter\def\csname cvlo@g2.TPR_default|perth|NB475|appraisal\endcsname{1.0}
\expandafter\def\csname cvhi@g2.TPR_default|perth|NB475|appraisal\endcsname{4.7}
\expandafter\def\csname cvn@g2.TPR_default|perth|NB475|appraisal\endcsname{8}
\expandafter\def\csname cvd@g2.TPR_default|perth|NB475|appraisal\endcsname{300}
\expandafter\def\csname cv@g2.TPR_default|perth|NB59|appraisal\endcsname{0.127}
\expandafter\def\csname cvlo@g2.TPR_default|perth|NB59|appraisal\endcsname{7.1}
\expandafter\def\csname cvhi@g2.TPR_default|perth|NB59|appraisal\endcsname{18.4}
\expandafter\def\csname cvn@g2.TPR_default|perth|NB59|appraisal\endcsname{38}
\expandafter\def\csname cvd@g2.TPR_default|perth|NB59|appraisal\endcsname{300}
\expandafter\def\csname cv@g2.TPR_default|perth|NB74|appraisal\endcsname{0.383}
\expandafter\def\csname cvlo@g2.TPR_default|perth|NB74|appraisal\endcsname{29.2}
\expandafter\def\csname cvhi@g2.TPR_default|perth|NB74|appraisal\endcsname{47.1}
\expandafter\def\csname cvn@g2.TPR_default|perth|NB74|appraisal\endcsname{115}
\expandafter\def\csname cvd@g2.TPR_default|perth|NB74|appraisal\endcsname{300}
\expandafter\def\csname cv@g2.TPR_default|perth|OP24_rand3_fec|appraisal\endcsname{0.993}
\expandafter\def\csname cvlo@g2.TPR_default|perth|OP24_rand3_fec|appraisal\endcsname{98.3}
\expandafter\def\csname cvhi@g2.TPR_default|perth|OP24_rand3_fec|appraisal\endcsname{100.0}
\expandafter\def\csname cvn@g2.TPR_default|perth|OP24_rand3_fec|appraisal\endcsname{298}
\expandafter\def\csname cvd@g2.TPR_default|perth|OP24_rand3_fec|appraisal\endcsname{300}
\expandafter\def\csname cv@g2.TPR_default|perth|OP24_rand3|appraisal\endcsname{0.997}
\expandafter\def\csname cvlo@g2.TPR_default|perth|OP24_rand3|appraisal\endcsname{99.0}
\expandafter\def\csname cvhi@g2.TPR_default|perth|OP24_rand3|appraisal\endcsname{100.0}
\expandafter\def\csname cvn@g2.TPR_default|perth|OP24_rand3|appraisal\endcsname{299}
\expandafter\def\csname cvd@g2.TPR_default|perth|OP24_rand3|appraisal\endcsname{300}
\expandafter\def\csname cv@g2.TPR_default|perth|OP24|appraisal\endcsname{0.997}
\expandafter\def\csname cvlo@g2.TPR_default|perth|OP24|appraisal\endcsname{99.0}
\expandafter\def\csname cvhi@g2.TPR_default|perth|OP24|appraisal\endcsname{100.0}
\expandafter\def\csname cvn@g2.TPR_default|perth|OP24|appraisal\endcsname{299}
\expandafter\def\csname cvd@g2.TPR_default|perth|OP24|appraisal\endcsname{300}
\expandafter\def\csname cv@g2.TPR_default|perth|P1_gil3|appraisal\endcsname{0.947}
\expandafter\def\csname cvlo@g2.TPR_default|perth|P1_gil3|appraisal\endcsname{91.4}
\expandafter\def\csname cvhi@g2.TPR_default|perth|P1_gil3|appraisal\endcsname{97.6}
\expandafter\def\csname cvn@g2.TPR_default|perth|P1_gil3|appraisal\endcsname{284}
\expandafter\def\csname cvd@g2.TPR_default|perth|P1_gil3|appraisal\endcsname{300}
\expandafter\def\csname cv@g2.TPR_default|perth|P1_rand3|appraisal\endcsname{0.94}
\expandafter\def\csname cvlo@g2.TPR_default|perth|P1_rand3|appraisal\endcsname{90.7}
\expandafter\def\csname cvhi@g2.TPR_default|perth|P1_rand3|appraisal\endcsname{97.0}
\expandafter\def\csname cvn@g2.TPR_default|perth|P1_rand3|appraisal\endcsname{282}
\expandafter\def\csname cvd@g2.TPR_default|perth|P1_rand3|appraisal\endcsname{300}
\expandafter\def\csname cv@g2.TPR_default|perth|P2_jbm10|appraisal\endcsname{0.803}
\expandafter\def\csname cvlo@g2.TPR_default|perth|P2_jbm10|appraisal\endcsname{74.9}
\expandafter\def\csname cvhi@g2.TPR_default|perth|P2_jbm10|appraisal\endcsname{85.6}
\expandafter\def\csname cvn@g2.TPR_default|perth|P2_jbm10|appraisal\endcsname{241}
\expandafter\def\csname cvd@g2.TPR_default|perth|P2_jbm10|appraisal\endcsname{300}
\expandafter\def\csname cv@g2.TPR_default|perth|P2_jbm5|appraisal\endcsname{0.83}
\expandafter\def\csname cvlo@g2.TPR_default|perth|P2_jbm5|appraisal\endcsname{77.7}
\expandafter\def\csname cvhi@g2.TPR_default|perth|P2_jbm5|appraisal\endcsname{87.9}
\expandafter\def\csname cvn@g2.TPR_default|perth|P2_jbm5|appraisal\endcsname{249}
\expandafter\def\csname cvd@g2.TPR_default|perth|P2_jbm5|appraisal\endcsname{300}
\expandafter\def\csname cv@g2.TPR_default|perth|P3_gil3|appraisal\endcsname{0.817}
\expandafter\def\csname cvlo@g2.TPR_default|perth|P3_gil3|appraisal\endcsname{75.1}
\expandafter\def\csname cvhi@g2.TPR_default|perth|P3_gil3|appraisal\endcsname{87.7}
\expandafter\def\csname cvn@g2.TPR_default|perth|P3_gil3|appraisal\endcsname{245}
\expandafter\def\csname cvd@g2.TPR_default|perth|P3_gil3|appraisal\endcsname{300}
\expandafter\def\csname cv@g2.TPR_default|perth|P3_rand3|appraisal\endcsname{0.807}
\expandafter\def\csname cvlo@g2.TPR_default|perth|P3_rand3|appraisal\endcsname{74.2}
\expandafter\def\csname cvhi@g2.TPR_default|perth|P3_rand3|appraisal\endcsname{86.8}
\expandafter\def\csname cvn@g2.TPR_default|perth|P3_rand3|appraisal\endcsname{242}
\expandafter\def\csname cvd@g2.TPR_default|perth|P3_rand3|appraisal\endcsname{300}
\expandafter\def\csname cv@g2.TPR_default|perth|WB660|appraisal\endcsname{0.217}
\expandafter\def\csname cvlo@g2.TPR_default|perth|WB660|appraisal\endcsname{15.6}
\expandafter\def\csname cvhi@g2.TPR_default|perth|WB660|appraisal\endcsname{28.3}
\expandafter\def\csname cvn@g2.TPR_default|perth|WB660|appraisal\endcsname{65}
\expandafter\def\csname cvd@g2.TPR_default|perth|WB660|appraisal\endcsname{300}
\expandafter\def\csname cv@g2.TPR_default|perth|WB885|appraisal\endcsname{0.763}
\expandafter\def\csname cvlo@g2.TPR_default|perth|WB885|appraisal\endcsname{69.2}
\expandafter\def\csname cvhi@g2.TPR_default|perth|WB885|appraisal\endcsname{83.0}
\expandafter\def\csname cvn@g2.TPR_default|perth|WB885|appraisal\endcsname{229}
\expandafter\def\csname cvd@g2.TPR_default|perth|WB885|appraisal\endcsname{300}
\expandafter\def\csname cv@g2.TPR_default|timbre|AP_g722_WB1265|appraisal\endcsname{0.973}
\expandafter\def\csname cvlo@g2.TPR_default|timbre|AP_g722_WB1265|appraisal\endcsname{95.6}
\expandafter\def\csname cvhi@g2.TPR_default|timbre|AP_g722_WB1265|appraisal\endcsname{99.0}
\expandafter\def\csname cvn@g2.TPR_default|timbre|AP_g722_WB1265|appraisal\endcsname{292}
\expandafter\def\csname cvd@g2.TPR_default|timbre|AP_g722_WB1265|appraisal\endcsname{300}
\expandafter\def\csname cv@g2.TPR_default|timbre|AP_opus16|appraisal\endcsname{1}
\expandafter\def\csname cvlo@g2.TPR_default|timbre|AP_opus16|appraisal\endcsname{100.0}
\expandafter\def\csname cvhi@g2.TPR_default|timbre|AP_opus16|appraisal\endcsname{100.0}
\expandafter\def\csname cvn@g2.TPR_default|timbre|AP_opus16|appraisal\endcsname{300}
\expandafter\def\csname cvd@g2.TPR_default|timbre|AP_opus16|appraisal\endcsname{300}
\expandafter\def\csname cv@g2.TPR_default|timbre|AP_ulaw_G729|appraisal\endcsname{0.0733}
\expandafter\def\csname cvlo@g2.TPR_default|timbre|AP_ulaw_G729|appraisal\endcsname{4.6}
\expandafter\def\csname cvhi@g2.TPR_default|timbre|AP_ulaw_G729|appraisal\endcsname{10.3}
\expandafter\def\csname cvn@g2.TPR_default|timbre|AP_ulaw_G729|appraisal\endcsname{22}
\expandafter\def\csname cvd@g2.TPR_default|timbre|AP_ulaw_G729|appraisal\endcsname{300}
\expandafter\def\csname cv@g2.TPR_default|timbre|AP_ulaw_NB122|appraisal\endcsname{0.34}
\expandafter\def\csname cvlo@g2.TPR_default|timbre|AP_ulaw_NB122|appraisal\endcsname{28.2}
\expandafter\def\csname cvhi@g2.TPR_default|timbre|AP_ulaw_NB122|appraisal\endcsname{39.7}
\expandafter\def\csname cvn@g2.TPR_default|timbre|AP_ulaw_NB122|appraisal\endcsname{102}
\expandafter\def\csname cvd@g2.TPR_default|timbre|AP_ulaw_NB122|appraisal\endcsname{300}
\expandafter\def\csname cv@g2.TPR_default|timbre|AP_ulaw_WB1265|appraisal\endcsname{0.78}
\expandafter\def\csname cvlo@g2.TPR_default|timbre|AP_ulaw_WB1265|appraisal\endcsname{72.5}
\expandafter\def\csname cvhi@g2.TPR_default|timbre|AP_ulaw_WB1265|appraisal\endcsname{83.3}
\expandafter\def\csname cvn@g2.TPR_default|timbre|AP_ulaw_WB1265|appraisal\endcsname{234}
\expandafter\def\csname cvd@g2.TPR_default|timbre|AP_ulaw_WB1265|appraisal\endcsname{300}
\expandafter\def\csname cv@g2.TPR_default|timbre|CA_jbm10|appraisal\endcsname{0.667}
\expandafter\def\csname cvlo@g2.TPR_default|timbre|CA_jbm10|appraisal\endcsname{61.2}
\expandafter\def\csname cvhi@g2.TPR_default|timbre|CA_jbm10|appraisal\endcsname{71.9}
\expandafter\def\csname cvn@g2.TPR_default|timbre|CA_jbm10|appraisal\endcsname{200}
\expandafter\def\csname cvd@g2.TPR_default|timbre|CA_jbm10|appraisal\endcsname{300}
\expandafter\def\csname cv@g2.TPR_default|timbre|CA_jbm5|appraisal\endcsname{0.663}
\expandafter\def\csname cvlo@g2.TPR_default|timbre|CA_jbm5|appraisal\endcsname{60.5}
\expandafter\def\csname cvhi@g2.TPR_default|timbre|CA_jbm5|appraisal\endcsname{71.7}
\expandafter\def\csname cvn@g2.TPR_default|timbre|CA_jbm5|appraisal\endcsname{199}
\expandafter\def\csname cvd@g2.TPR_default|timbre|CA_jbm5|appraisal\endcsname{300}
\expandafter\def\csname cv@g2.TPR_default|timbre|EVS_CA132|appraisal\endcsname{0.713}
\expandafter\def\csname cvlo@g2.TPR_default|timbre|EVS_CA132|appraisal\endcsname{66.5}
\expandafter\def\csname cvhi@g2.TPR_default|timbre|EVS_CA132|appraisal\endcsname{75.8}
\expandafter\def\csname cvn@g2.TPR_default|timbre|EVS_CA132|appraisal\endcsname{214}
\expandafter\def\csname cvd@g2.TPR_default|timbre|EVS_CA132|appraisal\endcsname{300}
\expandafter\def\csname cv@g2.TPR_default|timbre|EVS_IO1265|appraisal\endcsname{0.927}
\expandafter\def\csname cvlo@g2.TPR_default|timbre|EVS_IO1265|appraisal\endcsname{89.7}
\expandafter\def\csname cvhi@g2.TPR_default|timbre|EVS_IO1265|appraisal\endcsname{95.3}
\expandafter\def\csname cvn@g2.TPR_default|timbre|EVS_IO1265|appraisal\endcsname{278}
\expandafter\def\csname cvd@g2.TPR_default|timbre|EVS_IO1265|appraisal\endcsname{300}
\expandafter\def\csname cv@g2.TPR_default|timbre|EVS_SWB132|appraisal\endcsname{0.783}
\expandafter\def\csname cvlo@g2.TPR_default|timbre|EVS_SWB132|appraisal\endcsname{73.5}
\expandafter\def\csname cvhi@g2.TPR_default|timbre|EVS_SWB132|appraisal\endcsname{83.2}
\expandafter\def\csname cvn@g2.TPR_default|timbre|EVS_SWB132|appraisal\endcsname{235}
\expandafter\def\csname cvd@g2.TPR_default|timbre|EVS_SWB132|appraisal\endcsname{300}
\expandafter\def\csname cv@g2.TPR_default|timbre|EVS_SWB244|appraisal\endcsname{1}
\expandafter\def\csname cvlo@g2.TPR_default|timbre|EVS_SWB244|appraisal\endcsname{100.0}
\expandafter\def\csname cvhi@g2.TPR_default|timbre|EVS_SWB244|appraisal\endcsname{100.0}
\expandafter\def\csname cvn@g2.TPR_default|timbre|EVS_SWB244|appraisal\endcsname{300}
\expandafter\def\csname cvd@g2.TPR_default|timbre|EVS_SWB244|appraisal\endcsname{300}
\expandafter\def\csname cv@g2.TPR_default|timbre|G729_gil3|appraisal\endcsname{0.0833}
\expandafter\def\csname cvlo@g2.TPR_default|timbre|G729_gil3|appraisal\endcsname{5.1}
\expandafter\def\csname cvhi@g2.TPR_default|timbre|G729_gil3|appraisal\endcsname{11.7}
\expandafter\def\csname cvn@g2.TPR_default|timbre|G729_gil3|appraisal\endcsname{25}
\expandafter\def\csname cvd@g2.TPR_default|timbre|G729_gil3|appraisal\endcsname{300}
\expandafter\def\csname cv@g2.TPR_default|timbre|G729_rand3|appraisal\endcsname{0.1}
\expandafter\def\csname cvlo@g2.TPR_default|timbre|G729_rand3|appraisal\endcsname{6.6}
\expandafter\def\csname cvhi@g2.TPR_default|timbre|G729_rand3|appraisal\endcsname{13.5}
\expandafter\def\csname cvn@g2.TPR_default|timbre|G729_rand3|appraisal\endcsname{30}
\expandafter\def\csname cvd@g2.TPR_default|timbre|G729_rand3|appraisal\endcsname{300}
\expandafter\def\csname cv@g2.TPR_default|timbre|G729|appraisal\endcsname{0.11}
\expandafter\def\csname cvlo@g2.TPR_default|timbre|G729|appraisal\endcsname{7.5}
\expandafter\def\csname cvhi@g2.TPR_default|timbre|G729|appraisal\endcsname{14.7}
\expandafter\def\csname cvn@g2.TPR_default|timbre|G729|appraisal\endcsname{33}
\expandafter\def\csname cvd@g2.TPR_default|timbre|G729|appraisal\endcsname{300}
\expandafter\def\csname cv@g2.TPR_default|timbre|NB475|appraisal\endcsname{0.0133}
\expandafter\def\csname cvlo@g2.TPR_default|timbre|NB475|appraisal\endcsname{0.3}
\expandafter\def\csname cvhi@g2.TPR_default|timbre|NB475|appraisal\endcsname{2.7}
\expandafter\def\csname cvn@g2.TPR_default|timbre|NB475|appraisal\endcsname{4}
\expandafter\def\csname cvd@g2.TPR_default|timbre|NB475|appraisal\endcsname{300}
\expandafter\def\csname cv@g2.TPR_default|timbre|NB59|appraisal\endcsname{0.0333}
\expandafter\def\csname cvlo@g2.TPR_default|timbre|NB59|appraisal\endcsname{1.3}
\expandafter\def\csname cvhi@g2.TPR_default|timbre|NB59|appraisal\endcsname{5.7}
\expandafter\def\csname cvn@g2.TPR_default|timbre|NB59|appraisal\endcsname{10}
\expandafter\def\csname cvd@g2.TPR_default|timbre|NB59|appraisal\endcsname{300}
\expandafter\def\csname cv@g2.TPR_default|timbre|NB74|appraisal\endcsname{0.13}
\expandafter\def\csname cvlo@g2.TPR_default|timbre|NB74|appraisal\endcsname{8.6}
\expandafter\def\csname cvhi@g2.TPR_default|timbre|NB74|appraisal\endcsname{17.8}
\expandafter\def\csname cvn@g2.TPR_default|timbre|NB74|appraisal\endcsname{39}
\expandafter\def\csname cvd@g2.TPR_default|timbre|NB74|appraisal\endcsname{300}
\expandafter\def\csname cv@g2.TPR_default|timbre|OP24_rand3_fec|appraisal\endcsname{1}
\expandafter\def\csname cvlo@g2.TPR_default|timbre|OP24_rand3_fec|appraisal\endcsname{100.0}
\expandafter\def\csname cvhi@g2.TPR_default|timbre|OP24_rand3_fec|appraisal\endcsname{100.0}
\expandafter\def\csname cvn@g2.TPR_default|timbre|OP24_rand3_fec|appraisal\endcsname{300}
\expandafter\def\csname cvd@g2.TPR_default|timbre|OP24_rand3_fec|appraisal\endcsname{300}
\expandafter\def\csname cv@g2.TPR_default|timbre|OP24_rand3|appraisal\endcsname{1}
\expandafter\def\csname cvlo@g2.TPR_default|timbre|OP24_rand3|appraisal\endcsname{100.0}
\expandafter\def\csname cvhi@g2.TPR_default|timbre|OP24_rand3|appraisal\endcsname{100.0}
\expandafter\def\csname cvn@g2.TPR_default|timbre|OP24_rand3|appraisal\endcsname{300}
\expandafter\def\csname cvd@g2.TPR_default|timbre|OP24_rand3|appraisal\endcsname{300}
\expandafter\def\csname cv@g2.TPR_default|timbre|OP24|appraisal\endcsname{1}
\expandafter\def\csname cvlo@g2.TPR_default|timbre|OP24|appraisal\endcsname{100.0}
\expandafter\def\csname cvhi@g2.TPR_default|timbre|OP24|appraisal\endcsname{100.0}
\expandafter\def\csname cvn@g2.TPR_default|timbre|OP24|appraisal\endcsname{300}
\expandafter\def\csname cvd@g2.TPR_default|timbre|OP24|appraisal\endcsname{300}
\expandafter\def\csname cv@g2.TPR_default|timbre|P1_gil3|appraisal\endcsname{0.973}
\expandafter\def\csname cvlo@g2.TPR_default|timbre|P1_gil3|appraisal\endcsname{95.4}
\expandafter\def\csname cvhi@g2.TPR_default|timbre|P1_gil3|appraisal\endcsname{99.0}
\expandafter\def\csname cvn@g2.TPR_default|timbre|P1_gil3|appraisal\endcsname{292}
\expandafter\def\csname cvd@g2.TPR_default|timbre|P1_gil3|appraisal\endcsname{300}
\expandafter\def\csname cv@g2.TPR_default|timbre|P1_rand3|appraisal\endcsname{0.977}
\expandafter\def\csname cvlo@g2.TPR_default|timbre|P1_rand3|appraisal\endcsname{95.7}
\expandafter\def\csname cvhi@g2.TPR_default|timbre|P1_rand3|appraisal\endcsname{99.3}
\expandafter\def\csname cvn@g2.TPR_default|timbre|P1_rand3|appraisal\endcsname{293}
\expandafter\def\csname cvd@g2.TPR_default|timbre|P1_rand3|appraisal\endcsname{300}
\expandafter\def\csname cv@g2.TPR_default|timbre|P2_jbm10|appraisal\endcsname{0.783}
\expandafter\def\csname cvlo@g2.TPR_default|timbre|P2_jbm10|appraisal\endcsname{73.0}
\expandafter\def\csname cvhi@g2.TPR_default|timbre|P2_jbm10|appraisal\endcsname{83.3}
\expandafter\def\csname cvn@g2.TPR_default|timbre|P2_jbm10|appraisal\endcsname{235}
\expandafter\def\csname cvd@g2.TPR_default|timbre|P2_jbm10|appraisal\endcsname{300}
\expandafter\def\csname cv@g2.TPR_default|timbre|P2_jbm5|appraisal\endcsname{0.76}
\expandafter\def\csname cvlo@g2.TPR_default|timbre|P2_jbm5|appraisal\endcsname{70.7}
\expandafter\def\csname cvhi@g2.TPR_default|timbre|P2_jbm5|appraisal\endcsname{81.2}
\expandafter\def\csname cvn@g2.TPR_default|timbre|P2_jbm5|appraisal\endcsname{228}
\expandafter\def\csname cvd@g2.TPR_default|timbre|P2_jbm5|appraisal\endcsname{300}
\expandafter\def\csname cv@g2.TPR_default|timbre|P3_gil3|appraisal\endcsname{0.35}
\expandafter\def\csname cvlo@g2.TPR_default|timbre|P3_gil3|appraisal\endcsname{29.5}
\expandafter\def\csname cvhi@g2.TPR_default|timbre|P3_gil3|appraisal\endcsname{40.8}
\expandafter\def\csname cvn@g2.TPR_default|timbre|P3_gil3|appraisal\endcsname{105}
\expandafter\def\csname cvd@g2.TPR_default|timbre|P3_gil3|appraisal\endcsname{300}
\expandafter\def\csname cv@g2.TPR_default|timbre|P3_rand3|appraisal\endcsname{0.363}
\expandafter\def\csname cvlo@g2.TPR_default|timbre|P3_rand3|appraisal\endcsname{30.7}
\expandafter\def\csname cvhi@g2.TPR_default|timbre|P3_rand3|appraisal\endcsname{42.2}
\expandafter\def\csname cvn@g2.TPR_default|timbre|P3_rand3|appraisal\endcsname{109}
\expandafter\def\csname cvd@g2.TPR_default|timbre|P3_rand3|appraisal\endcsname{300}
\expandafter\def\csname cv@g2.TPR_default|timbre|WB660|appraisal\endcsname{0.46}
\expandafter\def\csname cvlo@g2.TPR_default|timbre|WB660|appraisal\endcsname{39.9}
\expandafter\def\csname cvhi@g2.TPR_default|timbre|WB660|appraisal\endcsname{52.5}
\expandafter\def\csname cvn@g2.TPR_default|timbre|WB660|appraisal\endcsname{138}
\expandafter\def\csname cvd@g2.TPR_default|timbre|WB660|appraisal\endcsname{300}
\expandafter\def\csname cv@g2.TPR_default|timbre|WB885|appraisal\endcsname{0.773}
\expandafter\def\csname cvlo@g2.TPR_default|timbre|WB885|appraisal\endcsname{72.8}
\expandafter\def\csname cvhi@g2.TPR_default|timbre|WB885|appraisal\endcsname{81.9}
\expandafter\def\csname cvn@g2.TPR_default|timbre|WB885|appraisal\endcsname{232}
\expandafter\def\csname cvd@g2.TPR_default|timbre|WB885|appraisal\endcsname{300}
\expandafter\def\csname cv@g2.TPR_default|wavmark|AP_g722_WB1265|appraisal\endcsname{0.05}
\expandafter\def\csname cvlo@g2.TPR_default|wavmark|AP_g722_WB1265|appraisal\endcsname{2.7}
\expandafter\def\csname cvhi@g2.TPR_default|wavmark|AP_g722_WB1265|appraisal\endcsname{7.6}
\expandafter\def\csname cvn@g2.TPR_default|wavmark|AP_g722_WB1265|appraisal\endcsname{15}
\expandafter\def\csname cvd@g2.TPR_default|wavmark|AP_g722_WB1265|appraisal\endcsname{300}
\expandafter\def\csname cv@g2.TPR_default|wavmark|AP_opus16|appraisal\endcsname{0.883}
\expandafter\def\csname cvlo@g2.TPR_default|wavmark|AP_opus16|appraisal\endcsname{84.6}
\expandafter\def\csname cvhi@g2.TPR_default|wavmark|AP_opus16|appraisal\endcsname{92.2}
\expandafter\def\csname cvn@g2.TPR_default|wavmark|AP_opus16|appraisal\endcsname{265}
\expandafter\def\csname cvd@g2.TPR_default|wavmark|AP_opus16|appraisal\endcsname{300}
\expandafter\def\csname cv@g2.TPR_default|wavmark|AP_ulaw_G729|appraisal\endcsname{0}
\expandafter\def\csname cvlo@g2.TPR_default|wavmark|AP_ulaw_G729|appraisal\endcsname{0.0}
\expandafter\def\csname cvhi@g2.TPR_default|wavmark|AP_ulaw_G729|appraisal\endcsname{0.0}
\expandafter\def\csname cvn@g2.TPR_default|wavmark|AP_ulaw_G729|appraisal\endcsname{0}
\expandafter\def\csname cvd@g2.TPR_default|wavmark|AP_ulaw_G729|appraisal\endcsname{300}
\expandafter\def\csname cv@g2.TPR_default|wavmark|AP_ulaw_NB122|appraisal\endcsname{0.0167}
\expandafter\def\csname cvlo@g2.TPR_default|wavmark|AP_ulaw_NB122|appraisal\endcsname{0.3}
\expandafter\def\csname cvhi@g2.TPR_default|wavmark|AP_ulaw_NB122|appraisal\endcsname{3.6}
\expandafter\def\csname cvn@g2.TPR_default|wavmark|AP_ulaw_NB122|appraisal\endcsname{5}
\expandafter\def\csname cvd@g2.TPR_default|wavmark|AP_ulaw_NB122|appraisal\endcsname{300}
\expandafter\def\csname cv@g2.TPR_default|wavmark|AP_ulaw_WB1265|appraisal\endcsname{0.0467}
\expandafter\def\csname cvlo@g2.TPR_default|wavmark|AP_ulaw_WB1265|appraisal\endcsname{2.6}
\expandafter\def\csname cvhi@g2.TPR_default|wavmark|AP_ulaw_WB1265|appraisal\endcsname{7.3}
\expandafter\def\csname cvn@g2.TPR_default|wavmark|AP_ulaw_WB1265|appraisal\endcsname{14}
\expandafter\def\csname cvd@g2.TPR_default|wavmark|AP_ulaw_WB1265|appraisal\endcsname{300}
\expandafter\def\csname cv@g2.TPR_default|wavmark|CA_jbm10|appraisal\endcsname{0}
\expandafter\def\csname cvlo@g2.TPR_default|wavmark|CA_jbm10|appraisal\endcsname{0.0}
\expandafter\def\csname cvhi@g2.TPR_default|wavmark|CA_jbm10|appraisal\endcsname{0.0}
\expandafter\def\csname cvn@g2.TPR_default|wavmark|CA_jbm10|appraisal\endcsname{0}
\expandafter\def\csname cvd@g2.TPR_default|wavmark|CA_jbm10|appraisal\endcsname{300}
\expandafter\def\csname cv@g2.TPR_default|wavmark|CA_jbm5|appraisal\endcsname{0}
\expandafter\def\csname cvlo@g2.TPR_default|wavmark|CA_jbm5|appraisal\endcsname{0.0}
\expandafter\def\csname cvhi@g2.TPR_default|wavmark|CA_jbm5|appraisal\endcsname{0.0}
\expandafter\def\csname cvn@g2.TPR_default|wavmark|CA_jbm5|appraisal\endcsname{0}
\expandafter\def\csname cvd@g2.TPR_default|wavmark|CA_jbm5|appraisal\endcsname{300}
\expandafter\def\csname cv@g2.TPR_default|wavmark|EVS_CA132|appraisal\endcsname{0}
\expandafter\def\csname cvlo@g2.TPR_default|wavmark|EVS_CA132|appraisal\endcsname{0.0}
\expandafter\def\csname cvhi@g2.TPR_default|wavmark|EVS_CA132|appraisal\endcsname{0.0}
\expandafter\def\csname cvn@g2.TPR_default|wavmark|EVS_CA132|appraisal\endcsname{0}
\expandafter\def\csname cvd@g2.TPR_default|wavmark|EVS_CA132|appraisal\endcsname{300}
\expandafter\def\csname cv@g2.TPR_default|wavmark|EVS_IO1265|appraisal\endcsname{0.08}
\expandafter\def\csname cvlo@g2.TPR_default|wavmark|EVS_IO1265|appraisal\endcsname{4.7}
\expandafter\def\csname cvhi@g2.TPR_default|wavmark|EVS_IO1265|appraisal\endcsname{11.8}
\expandafter\def\csname cvn@g2.TPR_default|wavmark|EVS_IO1265|appraisal\endcsname{24}
\expandafter\def\csname cvd@g2.TPR_default|wavmark|EVS_IO1265|appraisal\endcsname{300}
\expandafter\def\csname cv@g2.TPR_default|wavmark|EVS_SWB132|appraisal\endcsname{0.02}
\expandafter\def\csname cvlo@g2.TPR_default|wavmark|EVS_SWB132|appraisal\endcsname{0.7}
\expandafter\def\csname cvhi@g2.TPR_default|wavmark|EVS_SWB132|appraisal\endcsname{3.7}
\expandafter\def\csname cvn@g2.TPR_default|wavmark|EVS_SWB132|appraisal\endcsname{6}
\expandafter\def\csname cvd@g2.TPR_default|wavmark|EVS_SWB132|appraisal\endcsname{300}
\expandafter\def\csname cv@g2.TPR_default|wavmark|EVS_SWB244|appraisal\endcsname{0.937}
\expandafter\def\csname cvlo@g2.TPR_default|wavmark|EVS_SWB244|appraisal\endcsname{90.7}
\expandafter\def\csname cvhi@g2.TPR_default|wavmark|EVS_SWB244|appraisal\endcsname{96.3}
\expandafter\def\csname cvn@g2.TPR_default|wavmark|EVS_SWB244|appraisal\endcsname{281}
\expandafter\def\csname cvd@g2.TPR_default|wavmark|EVS_SWB244|appraisal\endcsname{300}
\expandafter\def\csname cv@g2.TPR_default|wavmark|G729_gil3|appraisal\endcsname{0}
\expandafter\def\csname cvlo@g2.TPR_default|wavmark|G729_gil3|appraisal\endcsname{0.0}
\expandafter\def\csname cvhi@g2.TPR_default|wavmark|G729_gil3|appraisal\endcsname{0.0}
\expandafter\def\csname cvn@g2.TPR_default|wavmark|G729_gil3|appraisal\endcsname{0}
\expandafter\def\csname cvd@g2.TPR_default|wavmark|G729_gil3|appraisal\endcsname{300}
\expandafter\def\csname cv@g2.TPR_default|wavmark|G729_rand3|appraisal\endcsname{0}
\expandafter\def\csname cvlo@g2.TPR_default|wavmark|G729_rand3|appraisal\endcsname{0.0}
\expandafter\def\csname cvhi@g2.TPR_default|wavmark|G729_rand3|appraisal\endcsname{0.0}
\expandafter\def\csname cvn@g2.TPR_default|wavmark|G729_rand3|appraisal\endcsname{0}
\expandafter\def\csname cvd@g2.TPR_default|wavmark|G729_rand3|appraisal\endcsname{300}
\expandafter\def\csname cv@g2.TPR_default|wavmark|G729|appraisal\endcsname{0}
\expandafter\def\csname cvlo@g2.TPR_default|wavmark|G729|appraisal\endcsname{0.0}
\expandafter\def\csname cvhi@g2.TPR_default|wavmark|G729|appraisal\endcsname{0.0}
\expandafter\def\csname cvn@g2.TPR_default|wavmark|G729|appraisal\endcsname{0}
\expandafter\def\csname cvd@g2.TPR_default|wavmark|G729|appraisal\endcsname{300}
\expandafter\def\csname cv@g2.TPR_default|wavmark|NB475|appraisal\endcsname{0}
\expandafter\def\csname cvlo@g2.TPR_default|wavmark|NB475|appraisal\endcsname{0.0}
\expandafter\def\csname cvhi@g2.TPR_default|wavmark|NB475|appraisal\endcsname{0.0}
\expandafter\def\csname cvn@g2.TPR_default|wavmark|NB475|appraisal\endcsname{0}
\expandafter\def\csname cvd@g2.TPR_default|wavmark|NB475|appraisal\endcsname{300}
\expandafter\def\csname cv@g2.TPR_default|wavmark|NB59|appraisal\endcsname{0}
\expandafter\def\csname cvlo@g2.TPR_default|wavmark|NB59|appraisal\endcsname{0.0}
\expandafter\def\csname cvhi@g2.TPR_default|wavmark|NB59|appraisal\endcsname{0.0}
\expandafter\def\csname cvn@g2.TPR_default|wavmark|NB59|appraisal\endcsname{0}
\expandafter\def\csname cvd@g2.TPR_default|wavmark|NB59|appraisal\endcsname{300}
\expandafter\def\csname cv@g2.TPR_default|wavmark|NB74|appraisal\endcsname{0.0033}
\expandafter\def\csname cvlo@g2.TPR_default|wavmark|NB74|appraisal\endcsname{0.0}
\expandafter\def\csname cvhi@g2.TPR_default|wavmark|NB74|appraisal\endcsname{1.0}
\expandafter\def\csname cvn@g2.TPR_default|wavmark|NB74|appraisal\endcsname{1}
\expandafter\def\csname cvd@g2.TPR_default|wavmark|NB74|appraisal\endcsname{300}
\expandafter\def\csname cv@g2.TPR_default|wavmark|OP24_rand3_fec|appraisal\endcsname{0.933}
\expandafter\def\csname cvlo@g2.TPR_default|wavmark|OP24_rand3_fec|appraisal\endcsname{90.1}
\expandafter\def\csname cvhi@g2.TPR_default|wavmark|OP24_rand3_fec|appraisal\endcsname{96.0}
\expandafter\def\csname cvn@g2.TPR_default|wavmark|OP24_rand3_fec|appraisal\endcsname{280}
\expandafter\def\csname cvd@g2.TPR_default|wavmark|OP24_rand3_fec|appraisal\endcsname{300}
\expandafter\def\csname cv@g2.TPR_default|wavmark|OP24_rand3|appraisal\endcsname{0.987}
\expandafter\def\csname cvlo@g2.TPR_default|wavmark|OP24_rand3|appraisal\endcsname{97.3}
\expandafter\def\csname cvhi@g2.TPR_default|wavmark|OP24_rand3|appraisal\endcsname{99.7}
\expandafter\def\csname cvn@g2.TPR_default|wavmark|OP24_rand3|appraisal\endcsname{296}
\expandafter\def\csname cvd@g2.TPR_default|wavmark|OP24_rand3|appraisal\endcsname{300}
\expandafter\def\csname cv@g2.TPR_default|wavmark|OP24|appraisal\endcsname{0.997}
\expandafter\def\csname cvlo@g2.TPR_default|wavmark|OP24|appraisal\endcsname{99.0}
\expandafter\def\csname cvhi@g2.TPR_default|wavmark|OP24|appraisal\endcsname{100.0}
\expandafter\def\csname cvn@g2.TPR_default|wavmark|OP24|appraisal\endcsname{299}
\expandafter\def\csname cvd@g2.TPR_default|wavmark|OP24|appraisal\endcsname{300}
\expandafter\def\csname cv@g2.TPR_default|wavmark|P1_gil3|appraisal\endcsname{0.0633}
\expandafter\def\csname cvlo@g2.TPR_default|wavmark|P1_gil3|appraisal\endcsname{3.7}
\expandafter\def\csname cvhi@g2.TPR_default|wavmark|P1_gil3|appraisal\endcsname{9.3}
\expandafter\def\csname cvn@g2.TPR_default|wavmark|P1_gil3|appraisal\endcsname{19}
\expandafter\def\csname cvd@g2.TPR_default|wavmark|P1_gil3|appraisal\endcsname{300}
\expandafter\def\csname cv@g2.TPR_default|wavmark|P1_rand3|appraisal\endcsname{0.0567}
\expandafter\def\csname cvlo@g2.TPR_default|wavmark|P1_rand3|appraisal\endcsname{3.3}
\expandafter\def\csname cvhi@g2.TPR_default|wavmark|P1_rand3|appraisal\endcsname{8.6}
\expandafter\def\csname cvn@g2.TPR_default|wavmark|P1_rand3|appraisal\endcsname{17}
\expandafter\def\csname cvd@g2.TPR_default|wavmark|P1_rand3|appraisal\endcsname{300}
\expandafter\def\csname cv@g2.TPR_default|wavmark|P2_jbm10|appraisal\endcsname{0.01}
\expandafter\def\csname cvlo@g2.TPR_default|wavmark|P2_jbm10|appraisal\endcsname{0.0}
\expandafter\def\csname cvhi@g2.TPR_default|wavmark|P2_jbm10|appraisal\endcsname{2.3}
\expandafter\def\csname cvn@g2.TPR_default|wavmark|P2_jbm10|appraisal\endcsname{3}
\expandafter\def\csname cvd@g2.TPR_default|wavmark|P2_jbm10|appraisal\endcsname{300}
\expandafter\def\csname cv@g2.TPR_default|wavmark|P2_jbm5|appraisal\endcsname{0.0133}
\expandafter\def\csname cvlo@g2.TPR_default|wavmark|P2_jbm5|appraisal\endcsname{0.3}
\expandafter\def\csname cvhi@g2.TPR_default|wavmark|P2_jbm5|appraisal\endcsname{2.7}
\expandafter\def\csname cvn@g2.TPR_default|wavmark|P2_jbm5|appraisal\endcsname{4}
\expandafter\def\csname cvd@g2.TPR_default|wavmark|P2_jbm5|appraisal\endcsname{300}
\expandafter\def\csname cv@g2.TPR_default|wavmark|P3_gil3|appraisal\endcsname{0.01}
\expandafter\def\csname cvlo@g2.TPR_default|wavmark|P3_gil3|appraisal\endcsname{0.0}
\expandafter\def\csname cvhi@g2.TPR_default|wavmark|P3_gil3|appraisal\endcsname{2.3}
\expandafter\def\csname cvn@g2.TPR_default|wavmark|P3_gil3|appraisal\endcsname{3}
\expandafter\def\csname cvd@g2.TPR_default|wavmark|P3_gil3|appraisal\endcsname{300}
\expandafter\def\csname cv@g2.TPR_default|wavmark|P3_rand3|appraisal\endcsname{0.0133}
\expandafter\def\csname cvlo@g2.TPR_default|wavmark|P3_rand3|appraisal\endcsname{0.0}
\expandafter\def\csname cvhi@g2.TPR_default|wavmark|P3_rand3|appraisal\endcsname{3.3}
\expandafter\def\csname cvn@g2.TPR_default|wavmark|P3_rand3|appraisal\endcsname{4}
\expandafter\def\csname cvd@g2.TPR_default|wavmark|P3_rand3|appraisal\endcsname{300}
\expandafter\def\csname cv@g2.TPR_default|wavmark|WB660|appraisal\endcsname{0}
\expandafter\def\csname cvlo@g2.TPR_default|wavmark|WB660|appraisal\endcsname{0.0}
\expandafter\def\csname cvhi@g2.TPR_default|wavmark|WB660|appraisal\endcsname{0.0}
\expandafter\def\csname cvn@g2.TPR_default|wavmark|WB660|appraisal\endcsname{0}
\expandafter\def\csname cvd@g2.TPR_default|wavmark|WB660|appraisal\endcsname{300}
\expandafter\def\csname cv@g2.TPR_default|wavmark|WB885|appraisal\endcsname{0}
\expandafter\def\csname cvlo@g2.TPR_default|wavmark|WB885|appraisal\endcsname{0.0}
\expandafter\def\csname cvhi@g2.TPR_default|wavmark|WB885|appraisal\endcsname{0.0}
\expandafter\def\csname cvn@g2.TPR_default|wavmark|WB885|appraisal\endcsname{0}
\expandafter\def\csname cvd@g2.TPR_default|wavmark|WB885|appraisal\endcsname{300}
\expandafter\def\csname cv@g2.TPR_lagcomp|audioseal_base_a0.5|AP_g722_WB1265|appraisal\endcsname{0.03}
\expandafter\def\csname cvlo@g2.TPR_lagcomp|audioseal_base_a0.5|AP_g722_WB1265|appraisal\endcsname{1.3}
\expandafter\def\csname cvhi@g2.TPR_lagcomp|audioseal_base_a0.5|AP_g722_WB1265|appraisal\endcsname{5.0}
\expandafter\def\csname cvn@g2.TPR_lagcomp|audioseal_base_a0.5|AP_g722_WB1265|appraisal\endcsname{9}
\expandafter\def\csname cvd@g2.TPR_lagcomp|audioseal_base_a0.5|AP_g722_WB1265|appraisal\endcsname{300}
\expandafter\def\csname cv@g2.TPR_lagcomp|audioseal_base_a0.5|AP_opus16|appraisal\endcsname{0.183}
\expandafter\def\csname cvlo@g2.TPR_lagcomp|audioseal_base_a0.5|AP_opus16|appraisal\endcsname{13.5}
\expandafter\def\csname cvhi@g2.TPR_lagcomp|audioseal_base_a0.5|AP_opus16|appraisal\endcsname{23.6}
\expandafter\def\csname cvn@g2.TPR_lagcomp|audioseal_base_a0.5|AP_opus16|appraisal\endcsname{55}
\expandafter\def\csname cvd@g2.TPR_lagcomp|audioseal_base_a0.5|AP_opus16|appraisal\endcsname{300}
\expandafter\def\csname cv@g2.TPR_lagcomp|audioseal_base_a0.5|AP_ulaw_G729|appraisal\endcsname{0}
\expandafter\def\csname cvlo@g2.TPR_lagcomp|audioseal_base_a0.5|AP_ulaw_G729|appraisal\endcsname{0.0}
\expandafter\def\csname cvhi@g2.TPR_lagcomp|audioseal_base_a0.5|AP_ulaw_G729|appraisal\endcsname{0.0}
\expandafter\def\csname cvn@g2.TPR_lagcomp|audioseal_base_a0.5|AP_ulaw_G729|appraisal\endcsname{0}
\expandafter\def\csname cvd@g2.TPR_lagcomp|audioseal_base_a0.5|AP_ulaw_G729|appraisal\endcsname{300}
\expandafter\def\csname cv@g2.TPR_lagcomp|audioseal_base_a0.5|AP_ulaw_NB122|appraisal\endcsname{0}
\expandafter\def\csname cvlo@g2.TPR_lagcomp|audioseal_base_a0.5|AP_ulaw_NB122|appraisal\endcsname{0.0}
\expandafter\def\csname cvhi@g2.TPR_lagcomp|audioseal_base_a0.5|AP_ulaw_NB122|appraisal\endcsname{0.0}
\expandafter\def\csname cvn@g2.TPR_lagcomp|audioseal_base_a0.5|AP_ulaw_NB122|appraisal\endcsname{0}
\expandafter\def\csname cvd@g2.TPR_lagcomp|audioseal_base_a0.5|AP_ulaw_NB122|appraisal\endcsname{300}
\expandafter\def\csname cv@g2.TPR_lagcomp|audioseal_base_a0.5|AP_ulaw_WB1265|appraisal\endcsname{0.0267}
\expandafter\def\csname cvlo@g2.TPR_lagcomp|audioseal_base_a0.5|AP_ulaw_WB1265|appraisal\endcsname{1.0}
\expandafter\def\csname cvhi@g2.TPR_lagcomp|audioseal_base_a0.5|AP_ulaw_WB1265|appraisal\endcsname{4.7}
\expandafter\def\csname cvn@g2.TPR_lagcomp|audioseal_base_a0.5|AP_ulaw_WB1265|appraisal\endcsname{8}
\expandafter\def\csname cvd@g2.TPR_lagcomp|audioseal_base_a0.5|AP_ulaw_WB1265|appraisal\endcsname{300}
\expandafter\def\csname cv@g2.TPR_lagcomp|audioseal_base_a0.5|G729_gil3|appraisal\endcsname{0}
\expandafter\def\csname cvlo@g2.TPR_lagcomp|audioseal_base_a0.5|G729_gil3|appraisal\endcsname{0.0}
\expandafter\def\csname cvhi@g2.TPR_lagcomp|audioseal_base_a0.5|G729_gil3|appraisal\endcsname{0.0}
\expandafter\def\csname cvn@g2.TPR_lagcomp|audioseal_base_a0.5|G729_gil3|appraisal\endcsname{0}
\expandafter\def\csname cvd@g2.TPR_lagcomp|audioseal_base_a0.5|G729_gil3|appraisal\endcsname{300}
\expandafter\def\csname cv@g2.TPR_lagcomp|audioseal_base_a0.5|G729_rand3|appraisal\endcsname{0}
\expandafter\def\csname cvlo@g2.TPR_lagcomp|audioseal_base_a0.5|G729_rand3|appraisal\endcsname{0.0}
\expandafter\def\csname cvhi@g2.TPR_lagcomp|audioseal_base_a0.5|G729_rand3|appraisal\endcsname{0.0}
\expandafter\def\csname cvn@g2.TPR_lagcomp|audioseal_base_a0.5|G729_rand3|appraisal\endcsname{0}
\expandafter\def\csname cvd@g2.TPR_lagcomp|audioseal_base_a0.5|G729_rand3|appraisal\endcsname{300}
\expandafter\def\csname cv@g2.TPR_lagcomp|audioseal_base_a0.5|G729|appraisal\endcsname{0}
\expandafter\def\csname cvlo@g2.TPR_lagcomp|audioseal_base_a0.5|G729|appraisal\endcsname{0.0}
\expandafter\def\csname cvhi@g2.TPR_lagcomp|audioseal_base_a0.5|G729|appraisal\endcsname{0.0}
\expandafter\def\csname cvn@g2.TPR_lagcomp|audioseal_base_a0.5|G729|appraisal\endcsname{0}
\expandafter\def\csname cvd@g2.TPR_lagcomp|audioseal_base_a0.5|G729|appraisal\endcsname{300}
\expandafter\def\csname cv@g2.TPR_lagcomp|audioseal_base_a0.5|NB475|appraisal\endcsname{0}
\expandafter\def\csname cvlo@g2.TPR_lagcomp|audioseal_base_a0.5|NB475|appraisal\endcsname{0.0}
\expandafter\def\csname cvhi@g2.TPR_lagcomp|audioseal_base_a0.5|NB475|appraisal\endcsname{0.0}
\expandafter\def\csname cvn@g2.TPR_lagcomp|audioseal_base_a0.5|NB475|appraisal\endcsname{0}
\expandafter\def\csname cvd@g2.TPR_lagcomp|audioseal_base_a0.5|NB475|appraisal\endcsname{300}
\expandafter\def\csname cv@g2.TPR_lagcomp|audioseal_base_a0.5|NB59|appraisal\endcsname{0}
\expandafter\def\csname cvlo@g2.TPR_lagcomp|audioseal_base_a0.5|NB59|appraisal\endcsname{0.0}
\expandafter\def\csname cvhi@g2.TPR_lagcomp|audioseal_base_a0.5|NB59|appraisal\endcsname{0.0}
\expandafter\def\csname cvn@g2.TPR_lagcomp|audioseal_base_a0.5|NB59|appraisal\endcsname{0}
\expandafter\def\csname cvd@g2.TPR_lagcomp|audioseal_base_a0.5|NB59|appraisal\endcsname{300}
\expandafter\def\csname cv@g2.TPR_lagcomp|audioseal_base_a0.5|NB74|appraisal\endcsname{0}
\expandafter\def\csname cvlo@g2.TPR_lagcomp|audioseal_base_a0.5|NB74|appraisal\endcsname{0.0}
\expandafter\def\csname cvhi@g2.TPR_lagcomp|audioseal_base_a0.5|NB74|appraisal\endcsname{0.0}
\expandafter\def\csname cvn@g2.TPR_lagcomp|audioseal_base_a0.5|NB74|appraisal\endcsname{0}
\expandafter\def\csname cvd@g2.TPR_lagcomp|audioseal_base_a0.5|NB74|appraisal\endcsname{300}
\expandafter\def\csname cv@g2.TPR_lagcomp|audioseal_base_a0.5|OP24_rand3_fec|appraisal\endcsname{0.31}
\expandafter\def\csname cvlo@g2.TPR_lagcomp|audioseal_base_a0.5|OP24_rand3_fec|appraisal\endcsname{24.4}
\expandafter\def\csname cvhi@g2.TPR_lagcomp|audioseal_base_a0.5|OP24_rand3_fec|appraisal\endcsname{37.9}
\expandafter\def\csname cvn@g2.TPR_lagcomp|audioseal_base_a0.5|OP24_rand3_fec|appraisal\endcsname{93}
\expandafter\def\csname cvd@g2.TPR_lagcomp|audioseal_base_a0.5|OP24_rand3_fec|appraisal\endcsname{300}
\expandafter\def\csname cv@g2.TPR_lagcomp|audioseal_base_a0.5|OP24_rand3|appraisal\endcsname{0.637}
\expandafter\def\csname cvlo@g2.TPR_lagcomp|audioseal_base_a0.5|OP24_rand3|appraisal\endcsname{57.7}
\expandafter\def\csname cvhi@g2.TPR_lagcomp|audioseal_base_a0.5|OP24_rand3|appraisal\endcsname{69.3}
\expandafter\def\csname cvn@g2.TPR_lagcomp|audioseal_base_a0.5|OP24_rand3|appraisal\endcsname{191}
\expandafter\def\csname cvd@g2.TPR_lagcomp|audioseal_base_a0.5|OP24_rand3|appraisal\endcsname{300}
\expandafter\def\csname cv@g2.TPR_lagcomp|audioseal_base_a0.5|OP24|appraisal\endcsname{0.7}
\expandafter\def\csname cvlo@g2.TPR_lagcomp|audioseal_base_a0.5|OP24|appraisal\endcsname{63.8}
\expandafter\def\csname cvhi@g2.TPR_lagcomp|audioseal_base_a0.5|OP24|appraisal\endcsname{75.8}
\expandafter\def\csname cvn@g2.TPR_lagcomp|audioseal_base_a0.5|OP24|appraisal\endcsname{210}
\expandafter\def\csname cvd@g2.TPR_lagcomp|audioseal_base_a0.5|OP24|appraisal\endcsname{300}
\expandafter\def\csname cv@g2.TPR_lagcomp|audioseal_base_a0.5|P1_gil3|appraisal\endcsname{0.0167}
\expandafter\def\csname cvlo@g2.TPR_lagcomp|audioseal_base_a0.5|P1_gil3|appraisal\endcsname{0.3}
\expandafter\def\csname cvhi@g2.TPR_lagcomp|audioseal_base_a0.5|P1_gil3|appraisal\endcsname{3.6}
\expandafter\def\csname cvn@g2.TPR_lagcomp|audioseal_base_a0.5|P1_gil3|appraisal\endcsname{5}
\expandafter\def\csname cvd@g2.TPR_lagcomp|audioseal_base_a0.5|P1_gil3|appraisal\endcsname{300}
\expandafter\def\csname cv@g2.TPR_lagcomp|audioseal_base_a0.5|P1_rand3|appraisal\endcsname{0.0167}
\expandafter\def\csname cvlo@g2.TPR_lagcomp|audioseal_base_a0.5|P1_rand3|appraisal\endcsname{0.6}
\expandafter\def\csname cvhi@g2.TPR_lagcomp|audioseal_base_a0.5|P1_rand3|appraisal\endcsname{3.3}
\expandafter\def\csname cvn@g2.TPR_lagcomp|audioseal_base_a0.5|P1_rand3|appraisal\endcsname{5}
\expandafter\def\csname cvd@g2.TPR_lagcomp|audioseal_base_a0.5|P1_rand3|appraisal\endcsname{300}
\expandafter\def\csname cv@g2.TPR_lagcomp|audioseal_base_a0.5|P3_gil3|appraisal\endcsname{0}
\expandafter\def\csname cvlo@g2.TPR_lagcomp|audioseal_base_a0.5|P3_gil3|appraisal\endcsname{0.0}
\expandafter\def\csname cvhi@g2.TPR_lagcomp|audioseal_base_a0.5|P3_gil3|appraisal\endcsname{0.0}
\expandafter\def\csname cvn@g2.TPR_lagcomp|audioseal_base_a0.5|P3_gil3|appraisal\endcsname{0}
\expandafter\def\csname cvd@g2.TPR_lagcomp|audioseal_base_a0.5|P3_gil3|appraisal\endcsname{300}
\expandafter\def\csname cv@g2.TPR_lagcomp|audioseal_base_a0.5|P3_rand3|appraisal\endcsname{0}
\expandafter\def\csname cvlo@g2.TPR_lagcomp|audioseal_base_a0.5|P3_rand3|appraisal\endcsname{0.0}
\expandafter\def\csname cvhi@g2.TPR_lagcomp|audioseal_base_a0.5|P3_rand3|appraisal\endcsname{0.0}
\expandafter\def\csname cvn@g2.TPR_lagcomp|audioseal_base_a0.5|P3_rand3|appraisal\endcsname{0}
\expandafter\def\csname cvd@g2.TPR_lagcomp|audioseal_base_a0.5|P3_rand3|appraisal\endcsname{300}
\expandafter\def\csname cv@g2.TPR_lagcomp|audioseal_base_a0.5|WB660|appraisal\endcsname{0}
\expandafter\def\csname cvlo@g2.TPR_lagcomp|audioseal_base_a0.5|WB660|appraisal\endcsname{0.0}
\expandafter\def\csname cvhi@g2.TPR_lagcomp|audioseal_base_a0.5|WB660|appraisal\endcsname{0.0}
\expandafter\def\csname cvn@g2.TPR_lagcomp|audioseal_base_a0.5|WB660|appraisal\endcsname{0}
\expandafter\def\csname cvd@g2.TPR_lagcomp|audioseal_base_a0.5|WB660|appraisal\endcsname{300}
\expandafter\def\csname cv@g2.TPR_lagcomp|audioseal_base_a0.5|WB885|appraisal\endcsname{0}
\expandafter\def\csname cvlo@g2.TPR_lagcomp|audioseal_base_a0.5|WB885|appraisal\endcsname{0.0}
\expandafter\def\csname cvhi@g2.TPR_lagcomp|audioseal_base_a0.5|WB885|appraisal\endcsname{0.0}
\expandafter\def\csname cvn@g2.TPR_lagcomp|audioseal_base_a0.5|WB885|appraisal\endcsname{0}
\expandafter\def\csname cvd@g2.TPR_lagcomp|audioseal_base_a0.5|WB885|appraisal\endcsname{300}
\expandafter\def\csname cv@g2.TPR_lagcomp|audioseal_base|AP_g722_WB1265|appraisal\endcsname{0.92}
\expandafter\def\csname cvlo@g2.TPR_lagcomp|audioseal_base|AP_g722_WB1265|appraisal\endcsname{88.7}
\expandafter\def\csname cvhi@g2.TPR_lagcomp|audioseal_base|AP_g722_WB1265|appraisal\endcsname{94.9}
\expandafter\def\csname cvn@g2.TPR_lagcomp|audioseal_base|AP_g722_WB1265|appraisal\endcsname{276}
\expandafter\def\csname cvd@g2.TPR_lagcomp|audioseal_base|AP_g722_WB1265|appraisal\endcsname{300}
\expandafter\def\csname cv@g2.TPR_lagcomp|audioseal_base|AP_opus16|appraisal\endcsname{1}
\expandafter\def\csname cvlo@g2.TPR_lagcomp|audioseal_base|AP_opus16|appraisal\endcsname{100.0}
\expandafter\def\csname cvhi@g2.TPR_lagcomp|audioseal_base|AP_opus16|appraisal\endcsname{100.0}
\expandafter\def\csname cvn@g2.TPR_lagcomp|audioseal_base|AP_opus16|appraisal\endcsname{300}
\expandafter\def\csname cvd@g2.TPR_lagcomp|audioseal_base|AP_opus16|appraisal\endcsname{300}
\expandafter\def\csname cv@g2.TPR_lagcomp|audioseal_base|AP_ulaw_G729|appraisal\endcsname{0.0567}
\expandafter\def\csname cvlo@g2.TPR_lagcomp|audioseal_base|AP_ulaw_G729|appraisal\endcsname{3.0}
\expandafter\def\csname cvhi@g2.TPR_lagcomp|audioseal_base|AP_ulaw_G729|appraisal\endcsname{8.4}
\expandafter\def\csname cvn@g2.TPR_lagcomp|audioseal_base|AP_ulaw_G729|appraisal\endcsname{17}
\expandafter\def\csname cvd@g2.TPR_lagcomp|audioseal_base|AP_ulaw_G729|appraisal\endcsname{300}
\expandafter\def\csname cv@g2.TPR_lagcomp|audioseal_base|AP_ulaw_NB122|appraisal\endcsname{0.853}
\expandafter\def\csname cvlo@g2.TPR_lagcomp|audioseal_base|AP_ulaw_NB122|appraisal\endcsname{80.0}
\expandafter\def\csname cvhi@g2.TPR_lagcomp|audioseal_base|AP_ulaw_NB122|appraisal\endcsname{89.9}
\expandafter\def\csname cvn@g2.TPR_lagcomp|audioseal_base|AP_ulaw_NB122|appraisal\endcsname{256}
\expandafter\def\csname cvd@g2.TPR_lagcomp|audioseal_base|AP_ulaw_NB122|appraisal\endcsname{300}
\expandafter\def\csname cv@g2.TPR_lagcomp|audioseal_base|AP_ulaw_WB1265|appraisal\endcsname{0.933}
\expandafter\def\csname cvlo@g2.TPR_lagcomp|audioseal_base|AP_ulaw_WB1265|appraisal\endcsname{89.6}
\expandafter\def\csname cvhi@g2.TPR_lagcomp|audioseal_base|AP_ulaw_WB1265|appraisal\endcsname{96.4}
\expandafter\def\csname cvn@g2.TPR_lagcomp|audioseal_base|AP_ulaw_WB1265|appraisal\endcsname{280}
\expandafter\def\csname cvd@g2.TPR_lagcomp|audioseal_base|AP_ulaw_WB1265|appraisal\endcsname{300}
\expandafter\def\csname cv@g2.TPR_lagcomp|audioseal_base|G729_gil3|appraisal\endcsname{0.0267}
\expandafter\def\csname cvlo@g2.TPR_lagcomp|audioseal_base|G729_gil3|appraisal\endcsname{0.7}
\expandafter\def\csname cvhi@g2.TPR_lagcomp|audioseal_base|G729_gil3|appraisal\endcsname{5.0}
\expandafter\def\csname cvn@g2.TPR_lagcomp|audioseal_base|G729_gil3|appraisal\endcsname{8}
\expandafter\def\csname cvd@g2.TPR_lagcomp|audioseal_base|G729_gil3|appraisal\endcsname{300}
\expandafter\def\csname cv@g2.TPR_lagcomp|audioseal_base|G729_rand3|appraisal\endcsname{0.0233}
\expandafter\def\csname cvlo@g2.TPR_lagcomp|audioseal_base|G729_rand3|appraisal\endcsname{0.7}
\expandafter\def\csname cvhi@g2.TPR_lagcomp|audioseal_base|G729_rand3|appraisal\endcsname{4.4}
\expandafter\def\csname cvn@g2.TPR_lagcomp|audioseal_base|G729_rand3|appraisal\endcsname{7}
\expandafter\def\csname cvd@g2.TPR_lagcomp|audioseal_base|G729_rand3|appraisal\endcsname{300}
\expandafter\def\csname cv@g2.TPR_lagcomp|audioseal_base|G729|appraisal\endcsname{0.04}
\expandafter\def\csname cvlo@g2.TPR_lagcomp|audioseal_base|G729|appraisal\endcsname{1.7}
\expandafter\def\csname cvhi@g2.TPR_lagcomp|audioseal_base|G729|appraisal\endcsname{6.8}
\expandafter\def\csname cvn@g2.TPR_lagcomp|audioseal_base|G729|appraisal\endcsname{12}
\expandafter\def\csname cvd@g2.TPR_lagcomp|audioseal_base|G729|appraisal\endcsname{300}
\expandafter\def\csname cv@g2.TPR_lagcomp|audioseal_base|NB475|appraisal\endcsname{0}
\expandafter\def\csname cvlo@g2.TPR_lagcomp|audioseal_base|NB475|appraisal\endcsname{0.0}
\expandafter\def\csname cvhi@g2.TPR_lagcomp|audioseal_base|NB475|appraisal\endcsname{0.0}
\expandafter\def\csname cvn@g2.TPR_lagcomp|audioseal_base|NB475|appraisal\endcsname{0}
\expandafter\def\csname cvd@g2.TPR_lagcomp|audioseal_base|NB475|appraisal\endcsname{300}
\expandafter\def\csname cv@g2.TPR_lagcomp|audioseal_base|NB59|appraisal\endcsname{0}
\expandafter\def\csname cvlo@g2.TPR_lagcomp|audioseal_base|NB59|appraisal\endcsname{0.0}
\expandafter\def\csname cvhi@g2.TPR_lagcomp|audioseal_base|NB59|appraisal\endcsname{0.0}
\expandafter\def\csname cvn@g2.TPR_lagcomp|audioseal_base|NB59|appraisal\endcsname{0}
\expandafter\def\csname cvd@g2.TPR_lagcomp|audioseal_base|NB59|appraisal\endcsname{300}
\expandafter\def\csname cv@g2.TPR_lagcomp|audioseal_base|NB74|appraisal\endcsname{0.08}
\expandafter\def\csname cvlo@g2.TPR_lagcomp|audioseal_base|NB74|appraisal\endcsname{4.9}
\expandafter\def\csname cvhi@g2.TPR_lagcomp|audioseal_base|NB74|appraisal\endcsname{11.5}
\expandafter\def\csname cvn@g2.TPR_lagcomp|audioseal_base|NB74|appraisal\endcsname{24}
\expandafter\def\csname cvd@g2.TPR_lagcomp|audioseal_base|NB74|appraisal\endcsname{300}
\expandafter\def\csname cv@g2.TPR_lagcomp|audioseal_base|OP24_rand3_fec|appraisal\endcsname{1}
\expandafter\def\csname cvlo@g2.TPR_lagcomp|audioseal_base|OP24_rand3_fec|appraisal\endcsname{100.0}
\expandafter\def\csname cvhi@g2.TPR_lagcomp|audioseal_base|OP24_rand3_fec|appraisal\endcsname{100.0}
\expandafter\def\csname cvn@g2.TPR_lagcomp|audioseal_base|OP24_rand3_fec|appraisal\endcsname{300}
\expandafter\def\csname cvd@g2.TPR_lagcomp|audioseal_base|OP24_rand3_fec|appraisal\endcsname{300}
\expandafter\def\csname cv@g2.TPR_lagcomp|audioseal_base|OP24_rand3|appraisal\endcsname{1}
\expandafter\def\csname cvlo@g2.TPR_lagcomp|audioseal_base|OP24_rand3|appraisal\endcsname{100.0}
\expandafter\def\csname cvhi@g2.TPR_lagcomp|audioseal_base|OP24_rand3|appraisal\endcsname{100.0}
\expandafter\def\csname cvn@g2.TPR_lagcomp|audioseal_base|OP24_rand3|appraisal\endcsname{300}
\expandafter\def\csname cvd@g2.TPR_lagcomp|audioseal_base|OP24_rand3|appraisal\endcsname{300}
\expandafter\def\csname cv@g2.TPR_lagcomp|audioseal_base|OP24|appraisal\endcsname{1}
\expandafter\def\csname cvlo@g2.TPR_lagcomp|audioseal_base|OP24|appraisal\endcsname{100.0}
\expandafter\def\csname cvhi@g2.TPR_lagcomp|audioseal_base|OP24|appraisal\endcsname{100.0}
\expandafter\def\csname cvn@g2.TPR_lagcomp|audioseal_base|OP24|appraisal\endcsname{300}
\expandafter\def\csname cvd@g2.TPR_lagcomp|audioseal_base|OP24|appraisal\endcsname{300}
\expandafter\def\csname cv@g2.TPR_lagcomp|audioseal_base|P1_gil3|appraisal\endcsname{0.867}
\expandafter\def\csname cvlo@g2.TPR_lagcomp|audioseal_base|P1_gil3|appraisal\endcsname{81.7}
\expandafter\def\csname cvhi@g2.TPR_lagcomp|audioseal_base|P1_gil3|appraisal\endcsname{91.2}
\expandafter\def\csname cvn@g2.TPR_lagcomp|audioseal_base|P1_gil3|appraisal\endcsname{260}
\expandafter\def\csname cvd@g2.TPR_lagcomp|audioseal_base|P1_gil3|appraisal\endcsname{300}
\expandafter\def\csname cv@g2.TPR_lagcomp|audioseal_base|P1_rand3|appraisal\endcsname{0.857}
\expandafter\def\csname cvlo@g2.TPR_lagcomp|audioseal_base|P1_rand3|appraisal\endcsname{80.6}
\expandafter\def\csname cvhi@g2.TPR_lagcomp|audioseal_base|P1_rand3|appraisal\endcsname{90.2}
\expandafter\def\csname cvn@g2.TPR_lagcomp|audioseal_base|P1_rand3|appraisal\endcsname{257}
\expandafter\def\csname cvd@g2.TPR_lagcomp|audioseal_base|P1_rand3|appraisal\endcsname{300}
\expandafter\def\csname cv@g2.TPR_lagcomp|audioseal_base|P3_gil3|appraisal\endcsname{0.81}
\expandafter\def\csname cvlo@g2.TPR_lagcomp|audioseal_base|P3_gil3|appraisal\endcsname{75.8}
\expandafter\def\csname cvhi@g2.TPR_lagcomp|audioseal_base|P3_gil3|appraisal\endcsname{85.9}
\expandafter\def\csname cvn@g2.TPR_lagcomp|audioseal_base|P3_gil3|appraisal\endcsname{243}
\expandafter\def\csname cvd@g2.TPR_lagcomp|audioseal_base|P3_gil3|appraisal\endcsname{300}
\expandafter\def\csname cv@g2.TPR_lagcomp|audioseal_base|P3_rand3|appraisal\endcsname{0.82}
\expandafter\def\csname cvlo@g2.TPR_lagcomp|audioseal_base|P3_rand3|appraisal\endcsname{76.4}
\expandafter\def\csname cvhi@g2.TPR_lagcomp|audioseal_base|P3_rand3|appraisal\endcsname{87.2}
\expandafter\def\csname cvn@g2.TPR_lagcomp|audioseal_base|P3_rand3|appraisal\endcsname{246}
\expandafter\def\csname cvd@g2.TPR_lagcomp|audioseal_base|P3_rand3|appraisal\endcsname{300}
\expandafter\def\csname cv@g2.TPR_lagcomp|audioseal_base|WB660|appraisal\endcsname{0.0133}
\expandafter\def\csname cvlo@g2.TPR_lagcomp|audioseal_base|WB660|appraisal\endcsname{0.3}
\expandafter\def\csname cvhi@g2.TPR_lagcomp|audioseal_base|WB660|appraisal\endcsname{2.7}
\expandafter\def\csname cvn@g2.TPR_lagcomp|audioseal_base|WB660|appraisal\endcsname{4}
\expandafter\def\csname cvd@g2.TPR_lagcomp|audioseal_base|WB660|appraisal\endcsname{300}
\expandafter\def\csname cv@g2.TPR_lagcomp|audioseal_base|WB885|appraisal\endcsname{0.26}
\expandafter\def\csname cvlo@g2.TPR_lagcomp|audioseal_base|WB885|appraisal\endcsname{20.5}
\expandafter\def\csname cvhi@g2.TPR_lagcomp|audioseal_base|WB885|appraisal\endcsname{31.6}
\expandafter\def\csname cvn@g2.TPR_lagcomp|audioseal_base|WB885|appraisal\endcsname{78}
\expandafter\def\csname cvd@g2.TPR_lagcomp|audioseal_base|WB885|appraisal\endcsname{300}
\expandafter\def\csname cv@g2.TPR_lagcomp|audioseal_streaming_a0.5|AP_g722_WB1265|appraisal\endcsname{0.35}
\expandafter\def\csname cvlo@g2.TPR_lagcomp|audioseal_streaming_a0.5|AP_g722_WB1265|appraisal\endcsname{27.7}
\expandafter\def\csname cvhi@g2.TPR_lagcomp|audioseal_streaming_a0.5|AP_g722_WB1265|appraisal\endcsname{43.0}
\expandafter\def\csname cvn@g2.TPR_lagcomp|audioseal_streaming_a0.5|AP_g722_WB1265|appraisal\endcsname{105}
\expandafter\def\csname cvd@g2.TPR_lagcomp|audioseal_streaming_a0.5|AP_g722_WB1265|appraisal\endcsname{300}
\expandafter\def\csname cv@g2.TPR_lagcomp|audioseal_streaming_a0.5|AP_opus16|appraisal\endcsname{0.82}
\expandafter\def\csname cvlo@g2.TPR_lagcomp|audioseal_streaming_a0.5|AP_opus16|appraisal\endcsname{75.4}
\expandafter\def\csname cvhi@g2.TPR_lagcomp|audioseal_streaming_a0.5|AP_opus16|appraisal\endcsname{88.6}
\expandafter\def\csname cvn@g2.TPR_lagcomp|audioseal_streaming_a0.5|AP_opus16|appraisal\endcsname{246}
\expandafter\def\csname cvd@g2.TPR_lagcomp|audioseal_streaming_a0.5|AP_opus16|appraisal\endcsname{300}
\expandafter\def\csname cv@g2.TPR_lagcomp|audioseal_streaming_a0.5|AP_ulaw_G729|appraisal\endcsname{0}
\expandafter\def\csname cvlo@g2.TPR_lagcomp|audioseal_streaming_a0.5|AP_ulaw_G729|appraisal\endcsname{0.0}
\expandafter\def\csname cvhi@g2.TPR_lagcomp|audioseal_streaming_a0.5|AP_ulaw_G729|appraisal\endcsname{0.0}
\expandafter\def\csname cvn@g2.TPR_lagcomp|audioseal_streaming_a0.5|AP_ulaw_G729|appraisal\endcsname{0}
\expandafter\def\csname cvd@g2.TPR_lagcomp|audioseal_streaming_a0.5|AP_ulaw_G729|appraisal\endcsname{300}
\expandafter\def\csname cv@g2.TPR_lagcomp|audioseal_streaming_a0.5|AP_ulaw_NB122|appraisal\endcsname{0}
\expandafter\def\csname cvlo@g2.TPR_lagcomp|audioseal_streaming_a0.5|AP_ulaw_NB122|appraisal\endcsname{0.0}
\expandafter\def\csname cvhi@g2.TPR_lagcomp|audioseal_streaming_a0.5|AP_ulaw_NB122|appraisal\endcsname{0.0}
\expandafter\def\csname cvn@g2.TPR_lagcomp|audioseal_streaming_a0.5|AP_ulaw_NB122|appraisal\endcsname{0}
\expandafter\def\csname cvd@g2.TPR_lagcomp|audioseal_streaming_a0.5|AP_ulaw_NB122|appraisal\endcsname{300}
\expandafter\def\csname cv@g2.TPR_lagcomp|audioseal_streaming_a0.5|AP_ulaw_WB1265|appraisal\endcsname{0}
\expandafter\def\csname cvlo@g2.TPR_lagcomp|audioseal_streaming_a0.5|AP_ulaw_WB1265|appraisal\endcsname{0.0}
\expandafter\def\csname cvhi@g2.TPR_lagcomp|audioseal_streaming_a0.5|AP_ulaw_WB1265|appraisal\endcsname{0.0}
\expandafter\def\csname cvn@g2.TPR_lagcomp|audioseal_streaming_a0.5|AP_ulaw_WB1265|appraisal\endcsname{0}
\expandafter\def\csname cvd@g2.TPR_lagcomp|audioseal_streaming_a0.5|AP_ulaw_WB1265|appraisal\endcsname{300}
\expandafter\def\csname cv@g2.TPR_lagcomp|audioseal_streaming_a0.5|G729_gil3|appraisal\endcsname{0}
\expandafter\def\csname cvlo@g2.TPR_lagcomp|audioseal_streaming_a0.5|G729_gil3|appraisal\endcsname{0.0}
\expandafter\def\csname cvhi@g2.TPR_lagcomp|audioseal_streaming_a0.5|G729_gil3|appraisal\endcsname{0.0}
\expandafter\def\csname cvn@g2.TPR_lagcomp|audioseal_streaming_a0.5|G729_gil3|appraisal\endcsname{0}
\expandafter\def\csname cvd@g2.TPR_lagcomp|audioseal_streaming_a0.5|G729_gil3|appraisal\endcsname{300}
\expandafter\def\csname cv@g2.TPR_lagcomp|audioseal_streaming_a0.5|G729_rand3|appraisal\endcsname{0}
\expandafter\def\csname cvlo@g2.TPR_lagcomp|audioseal_streaming_a0.5|G729_rand3|appraisal\endcsname{0.0}
\expandafter\def\csname cvhi@g2.TPR_lagcomp|audioseal_streaming_a0.5|G729_rand3|appraisal\endcsname{0.0}
\expandafter\def\csname cvn@g2.TPR_lagcomp|audioseal_streaming_a0.5|G729_rand3|appraisal\endcsname{0}
\expandafter\def\csname cvd@g2.TPR_lagcomp|audioseal_streaming_a0.5|G729_rand3|appraisal\endcsname{300}
\expandafter\def\csname cv@g2.TPR_lagcomp|audioseal_streaming_a0.5|G729|appraisal\endcsname{0}
\expandafter\def\csname cvlo@g2.TPR_lagcomp|audioseal_streaming_a0.5|G729|appraisal\endcsname{0.0}
\expandafter\def\csname cvhi@g2.TPR_lagcomp|audioseal_streaming_a0.5|G729|appraisal\endcsname{0.0}
\expandafter\def\csname cvn@g2.TPR_lagcomp|audioseal_streaming_a0.5|G729|appraisal\endcsname{0}
\expandafter\def\csname cvd@g2.TPR_lagcomp|audioseal_streaming_a0.5|G729|appraisal\endcsname{300}
\expandafter\def\csname cv@g2.TPR_lagcomp|audioseal_streaming_a0.5|NB475|appraisal\endcsname{0}
\expandafter\def\csname cvlo@g2.TPR_lagcomp|audioseal_streaming_a0.5|NB475|appraisal\endcsname{0.0}
\expandafter\def\csname cvhi@g2.TPR_lagcomp|audioseal_streaming_a0.5|NB475|appraisal\endcsname{0.0}
\expandafter\def\csname cvn@g2.TPR_lagcomp|audioseal_streaming_a0.5|NB475|appraisal\endcsname{0}
\expandafter\def\csname cvd@g2.TPR_lagcomp|audioseal_streaming_a0.5|NB475|appraisal\endcsname{300}
\expandafter\def\csname cv@g2.TPR_lagcomp|audioseal_streaming_a0.5|NB59|appraisal\endcsname{0}
\expandafter\def\csname cvlo@g2.TPR_lagcomp|audioseal_streaming_a0.5|NB59|appraisal\endcsname{0.0}
\expandafter\def\csname cvhi@g2.TPR_lagcomp|audioseal_streaming_a0.5|NB59|appraisal\endcsname{0.0}
\expandafter\def\csname cvn@g2.TPR_lagcomp|audioseal_streaming_a0.5|NB59|appraisal\endcsname{0}
\expandafter\def\csname cvd@g2.TPR_lagcomp|audioseal_streaming_a0.5|NB59|appraisal\endcsname{300}
\expandafter\def\csname cv@g2.TPR_lagcomp|audioseal_streaming_a0.5|NB74|appraisal\endcsname{0}
\expandafter\def\csname cvlo@g2.TPR_lagcomp|audioseal_streaming_a0.5|NB74|appraisal\endcsname{0.0}
\expandafter\def\csname cvhi@g2.TPR_lagcomp|audioseal_streaming_a0.5|NB74|appraisal\endcsname{0.0}
\expandafter\def\csname cvn@g2.TPR_lagcomp|audioseal_streaming_a0.5|NB74|appraisal\endcsname{0}
\expandafter\def\csname cvd@g2.TPR_lagcomp|audioseal_streaming_a0.5|NB74|appraisal\endcsname{300}
\expandafter\def\csname cv@g2.TPR_lagcomp|audioseal_streaming_a0.5|OP24_rand3_fec|appraisal\endcsname{0.99}
\expandafter\def\csname cvlo@g2.TPR_lagcomp|audioseal_streaming_a0.5|OP24_rand3_fec|appraisal\endcsname{97.7}
\expandafter\def\csname cvhi@g2.TPR_lagcomp|audioseal_streaming_a0.5|OP24_rand3_fec|appraisal\endcsname{100.0}
\expandafter\def\csname cvn@g2.TPR_lagcomp|audioseal_streaming_a0.5|OP24_rand3_fec|appraisal\endcsname{297}
\expandafter\def\csname cvd@g2.TPR_lagcomp|audioseal_streaming_a0.5|OP24_rand3_fec|appraisal\endcsname{300}
\expandafter\def\csname cv@g2.TPR_lagcomp|audioseal_streaming_a0.5|OP24_rand3|appraisal\endcsname{1}
\expandafter\def\csname cvlo@g2.TPR_lagcomp|audioseal_streaming_a0.5|OP24_rand3|appraisal\endcsname{100.0}
\expandafter\def\csname cvhi@g2.TPR_lagcomp|audioseal_streaming_a0.5|OP24_rand3|appraisal\endcsname{100.0}
\expandafter\def\csname cvn@g2.TPR_lagcomp|audioseal_streaming_a0.5|OP24_rand3|appraisal\endcsname{300}
\expandafter\def\csname cvd@g2.TPR_lagcomp|audioseal_streaming_a0.5|OP24_rand3|appraisal\endcsname{300}
\expandafter\def\csname cv@g2.TPR_lagcomp|audioseal_streaming_a0.5|OP24|appraisal\endcsname{1}
\expandafter\def\csname cvlo@g2.TPR_lagcomp|audioseal_streaming_a0.5|OP24|appraisal\endcsname{100.0}
\expandafter\def\csname cvhi@g2.TPR_lagcomp|audioseal_streaming_a0.5|OP24|appraisal\endcsname{100.0}
\expandafter\def\csname cvn@g2.TPR_lagcomp|audioseal_streaming_a0.5|OP24|appraisal\endcsname{300}
\expandafter\def\csname cvd@g2.TPR_lagcomp|audioseal_streaming_a0.5|OP24|appraisal\endcsname{300}
\expandafter\def\csname cv@g2.TPR_lagcomp|audioseal_streaming_a0.5|P1_gil3|appraisal\endcsname{0.457}
\expandafter\def\csname cvlo@g2.TPR_lagcomp|audioseal_streaming_a0.5|P1_gil3|appraisal\endcsname{38.2}
\expandafter\def\csname cvhi@g2.TPR_lagcomp|audioseal_streaming_a0.5|P1_gil3|appraisal\endcsname{53.6}
\expandafter\def\csname cvn@g2.TPR_lagcomp|audioseal_streaming_a0.5|P1_gil3|appraisal\endcsname{137}
\expandafter\def\csname cvd@g2.TPR_lagcomp|audioseal_streaming_a0.5|P1_gil3|appraisal\endcsname{300}
\expandafter\def\csname cv@g2.TPR_lagcomp|audioseal_streaming_a0.5|P1_rand3|appraisal\endcsname{0.453}
\expandafter\def\csname cvlo@g2.TPR_lagcomp|audioseal_streaming_a0.5|P1_rand3|appraisal\endcsname{38.0}
\expandafter\def\csname cvhi@g2.TPR_lagcomp|audioseal_streaming_a0.5|P1_rand3|appraisal\endcsname{52.9}
\expandafter\def\csname cvn@g2.TPR_lagcomp|audioseal_streaming_a0.5|P1_rand3|appraisal\endcsname{136}
\expandafter\def\csname cvd@g2.TPR_lagcomp|audioseal_streaming_a0.5|P1_rand3|appraisal\endcsname{300}
\expandafter\def\csname cv@g2.TPR_lagcomp|audioseal_streaming_a0.5|P3_gil3|appraisal\endcsname{0}
\expandafter\def\csname cvlo@g2.TPR_lagcomp|audioseal_streaming_a0.5|P3_gil3|appraisal\endcsname{0.0}
\expandafter\def\csname cvhi@g2.TPR_lagcomp|audioseal_streaming_a0.5|P3_gil3|appraisal\endcsname{0.0}
\expandafter\def\csname cvn@g2.TPR_lagcomp|audioseal_streaming_a0.5|P3_gil3|appraisal\endcsname{0}
\expandafter\def\csname cvd@g2.TPR_lagcomp|audioseal_streaming_a0.5|P3_gil3|appraisal\endcsname{300}
\expandafter\def\csname cv@g2.TPR_lagcomp|audioseal_streaming_a0.5|P3_rand3|appraisal\endcsname{0}
\expandafter\def\csname cvlo@g2.TPR_lagcomp|audioseal_streaming_a0.5|P3_rand3|appraisal\endcsname{0.0}
\expandafter\def\csname cvhi@g2.TPR_lagcomp|audioseal_streaming_a0.5|P3_rand3|appraisal\endcsname{0.0}
\expandafter\def\csname cvn@g2.TPR_lagcomp|audioseal_streaming_a0.5|P3_rand3|appraisal\endcsname{0}
\expandafter\def\csname cvd@g2.TPR_lagcomp|audioseal_streaming_a0.5|P3_rand3|appraisal\endcsname{300}
\expandafter\def\csname cv@g2.TPR_lagcomp|audioseal_streaming_a0.5|WB660|appraisal\endcsname{0}
\expandafter\def\csname cvlo@g2.TPR_lagcomp|audioseal_streaming_a0.5|WB660|appraisal\endcsname{0.0}
\expandafter\def\csname cvhi@g2.TPR_lagcomp|audioseal_streaming_a0.5|WB660|appraisal\endcsname{0.0}
\expandafter\def\csname cvn@g2.TPR_lagcomp|audioseal_streaming_a0.5|WB660|appraisal\endcsname{0}
\expandafter\def\csname cvd@g2.TPR_lagcomp|audioseal_streaming_a0.5|WB660|appraisal\endcsname{300}
\expandafter\def\csname cv@g2.TPR_lagcomp|audioseal_streaming_a0.5|WB885|appraisal\endcsname{0}
\expandafter\def\csname cvlo@g2.TPR_lagcomp|audioseal_streaming_a0.5|WB885|appraisal\endcsname{0.0}
\expandafter\def\csname cvhi@g2.TPR_lagcomp|audioseal_streaming_a0.5|WB885|appraisal\endcsname{0.0}
\expandafter\def\csname cvn@g2.TPR_lagcomp|audioseal_streaming_a0.5|WB885|appraisal\endcsname{0}
\expandafter\def\csname cvd@g2.TPR_lagcomp|audioseal_streaming_a0.5|WB885|appraisal\endcsname{300}
\expandafter\def\csname cv@g2.TPR_lagcomp|audioseal_streaming|AP_g722_WB1265|appraisal\endcsname{1}
\expandafter\def\csname cvlo@g2.TPR_lagcomp|audioseal_streaming|AP_g722_WB1265|appraisal\endcsname{100.0}
\expandafter\def\csname cvhi@g2.TPR_lagcomp|audioseal_streaming|AP_g722_WB1265|appraisal\endcsname{100.0}
\expandafter\def\csname cvn@g2.TPR_lagcomp|audioseal_streaming|AP_g722_WB1265|appraisal\endcsname{300}
\expandafter\def\csname cvd@g2.TPR_lagcomp|audioseal_streaming|AP_g722_WB1265|appraisal\endcsname{300}
\expandafter\def\csname cv@g2.TPR_lagcomp|audioseal_streaming|AP_opus16|appraisal\endcsname{1}
\expandafter\def\csname cvlo@g2.TPR_lagcomp|audioseal_streaming|AP_opus16|appraisal\endcsname{100.0}
\expandafter\def\csname cvhi@g2.TPR_lagcomp|audioseal_streaming|AP_opus16|appraisal\endcsname{100.0}
\expandafter\def\csname cvn@g2.TPR_lagcomp|audioseal_streaming|AP_opus16|appraisal\endcsname{300}
\expandafter\def\csname cvd@g2.TPR_lagcomp|audioseal_streaming|AP_opus16|appraisal\endcsname{300}
\expandafter\def\csname cv@g2.TPR_lagcomp|audioseal_streaming|AP_ulaw_G729|appraisal\endcsname{0}
\expandafter\def\csname cvlo@g2.TPR_lagcomp|audioseal_streaming|AP_ulaw_G729|appraisal\endcsname{0.0}
\expandafter\def\csname cvhi@g2.TPR_lagcomp|audioseal_streaming|AP_ulaw_G729|appraisal\endcsname{0.0}
\expandafter\def\csname cvn@g2.TPR_lagcomp|audioseal_streaming|AP_ulaw_G729|appraisal\endcsname{0}
\expandafter\def\csname cvd@g2.TPR_lagcomp|audioseal_streaming|AP_ulaw_G729|appraisal\endcsname{300}
\expandafter\def\csname cv@g2.TPR_lagcomp|audioseal_streaming|AP_ulaw_NB122|appraisal\endcsname{0}
\expandafter\def\csname cvlo@g2.TPR_lagcomp|audioseal_streaming|AP_ulaw_NB122|appraisal\endcsname{0.0}
\expandafter\def\csname cvhi@g2.TPR_lagcomp|audioseal_streaming|AP_ulaw_NB122|appraisal\endcsname{0.0}
\expandafter\def\csname cvn@g2.TPR_lagcomp|audioseal_streaming|AP_ulaw_NB122|appraisal\endcsname{0}
\expandafter\def\csname cvd@g2.TPR_lagcomp|audioseal_streaming|AP_ulaw_NB122|appraisal\endcsname{300}
\expandafter\def\csname cv@g2.TPR_lagcomp|audioseal_streaming|AP_ulaw_WB1265|appraisal\endcsname{0}
\expandafter\def\csname cvlo@g2.TPR_lagcomp|audioseal_streaming|AP_ulaw_WB1265|appraisal\endcsname{0.0}
\expandafter\def\csname cvhi@g2.TPR_lagcomp|audioseal_streaming|AP_ulaw_WB1265|appraisal\endcsname{0.0}
\expandafter\def\csname cvn@g2.TPR_lagcomp|audioseal_streaming|AP_ulaw_WB1265|appraisal\endcsname{0}
\expandafter\def\csname cvd@g2.TPR_lagcomp|audioseal_streaming|AP_ulaw_WB1265|appraisal\endcsname{300}
\expandafter\def\csname cv@g2.TPR_lagcomp|audioseal_streaming|G729_gil3|appraisal\endcsname{0}
\expandafter\def\csname cvlo@g2.TPR_lagcomp|audioseal_streaming|G729_gil3|appraisal\endcsname{0.0}
\expandafter\def\csname cvhi@g2.TPR_lagcomp|audioseal_streaming|G729_gil3|appraisal\endcsname{0.0}
\expandafter\def\csname cvn@g2.TPR_lagcomp|audioseal_streaming|G729_gil3|appraisal\endcsname{0}
\expandafter\def\csname cvd@g2.TPR_lagcomp|audioseal_streaming|G729_gil3|appraisal\endcsname{300}
\expandafter\def\csname cv@g2.TPR_lagcomp|audioseal_streaming|G729_rand3|appraisal\endcsname{0}
\expandafter\def\csname cvlo@g2.TPR_lagcomp|audioseal_streaming|G729_rand3|appraisal\endcsname{0.0}
\expandafter\def\csname cvhi@g2.TPR_lagcomp|audioseal_streaming|G729_rand3|appraisal\endcsname{0.0}
\expandafter\def\csname cvn@g2.TPR_lagcomp|audioseal_streaming|G729_rand3|appraisal\endcsname{0}
\expandafter\def\csname cvd@g2.TPR_lagcomp|audioseal_streaming|G729_rand3|appraisal\endcsname{300}
\expandafter\def\csname cv@g2.TPR_lagcomp|audioseal_streaming|G729|appraisal\endcsname{0}
\expandafter\def\csname cvlo@g2.TPR_lagcomp|audioseal_streaming|G729|appraisal\endcsname{0.0}
\expandafter\def\csname cvhi@g2.TPR_lagcomp|audioseal_streaming|G729|appraisal\endcsname{0.0}
\expandafter\def\csname cvn@g2.TPR_lagcomp|audioseal_streaming|G729|appraisal\endcsname{0}
\expandafter\def\csname cvd@g2.TPR_lagcomp|audioseal_streaming|G729|appraisal\endcsname{300}
\expandafter\def\csname cv@g2.TPR_lagcomp|audioseal_streaming|NB475|appraisal\endcsname{0}
\expandafter\def\csname cvlo@g2.TPR_lagcomp|audioseal_streaming|NB475|appraisal\endcsname{0.0}
\expandafter\def\csname cvhi@g2.TPR_lagcomp|audioseal_streaming|NB475|appraisal\endcsname{0.0}
\expandafter\def\csname cvn@g2.TPR_lagcomp|audioseal_streaming|NB475|appraisal\endcsname{0}
\expandafter\def\csname cvd@g2.TPR_lagcomp|audioseal_streaming|NB475|appraisal\endcsname{300}
\expandafter\def\csname cv@g2.TPR_lagcomp|audioseal_streaming|NB59|appraisal\endcsname{0}
\expandafter\def\csname cvlo@g2.TPR_lagcomp|audioseal_streaming|NB59|appraisal\endcsname{0.0}
\expandafter\def\csname cvhi@g2.TPR_lagcomp|audioseal_streaming|NB59|appraisal\endcsname{0.0}
\expandafter\def\csname cvn@g2.TPR_lagcomp|audioseal_streaming|NB59|appraisal\endcsname{0}
\expandafter\def\csname cvd@g2.TPR_lagcomp|audioseal_streaming|NB59|appraisal\endcsname{300}
\expandafter\def\csname cv@g2.TPR_lagcomp|audioseal_streaming|NB74|appraisal\endcsname{0}
\expandafter\def\csname cvlo@g2.TPR_lagcomp|audioseal_streaming|NB74|appraisal\endcsname{0.0}
\expandafter\def\csname cvhi@g2.TPR_lagcomp|audioseal_streaming|NB74|appraisal\endcsname{0.0}
\expandafter\def\csname cvn@g2.TPR_lagcomp|audioseal_streaming|NB74|appraisal\endcsname{0}
\expandafter\def\csname cvd@g2.TPR_lagcomp|audioseal_streaming|NB74|appraisal\endcsname{300}
\expandafter\def\csname cv@g2.TPR_lagcomp|audioseal_streaming|OP24_rand3_fec|appraisal\endcsname{1}
\expandafter\def\csname cvlo@g2.TPR_lagcomp|audioseal_streaming|OP24_rand3_fec|appraisal\endcsname{100.0}
\expandafter\def\csname cvhi@g2.TPR_lagcomp|audioseal_streaming|OP24_rand3_fec|appraisal\endcsname{100.0}
\expandafter\def\csname cvn@g2.TPR_lagcomp|audioseal_streaming|OP24_rand3_fec|appraisal\endcsname{300}
\expandafter\def\csname cvd@g2.TPR_lagcomp|audioseal_streaming|OP24_rand3_fec|appraisal\endcsname{300}
\expandafter\def\csname cv@g2.TPR_lagcomp|audioseal_streaming|OP24_rand3|appraisal\endcsname{1}
\expandafter\def\csname cvlo@g2.TPR_lagcomp|audioseal_streaming|OP24_rand3|appraisal\endcsname{100.0}
\expandafter\def\csname cvhi@g2.TPR_lagcomp|audioseal_streaming|OP24_rand3|appraisal\endcsname{100.0}
\expandafter\def\csname cvn@g2.TPR_lagcomp|audioseal_streaming|OP24_rand3|appraisal\endcsname{300}
\expandafter\def\csname cvd@g2.TPR_lagcomp|audioseal_streaming|OP24_rand3|appraisal\endcsname{300}
\expandafter\def\csname cv@g2.TPR_lagcomp|audioseal_streaming|OP24|appraisal\endcsname{1}
\expandafter\def\csname cvlo@g2.TPR_lagcomp|audioseal_streaming|OP24|appraisal\endcsname{100.0}
\expandafter\def\csname cvhi@g2.TPR_lagcomp|audioseal_streaming|OP24|appraisal\endcsname{100.0}
\expandafter\def\csname cvn@g2.TPR_lagcomp|audioseal_streaming|OP24|appraisal\endcsname{300}
\expandafter\def\csname cvd@g2.TPR_lagcomp|audioseal_streaming|OP24|appraisal\endcsname{300}
\expandafter\def\csname cv@g2.TPR_lagcomp|audioseal_streaming|P1_gil3|appraisal\endcsname{1}
\expandafter\def\csname cvlo@g2.TPR_lagcomp|audioseal_streaming|P1_gil3|appraisal\endcsname{100.0}
\expandafter\def\csname cvhi@g2.TPR_lagcomp|audioseal_streaming|P1_gil3|appraisal\endcsname{100.0}
\expandafter\def\csname cvn@g2.TPR_lagcomp|audioseal_streaming|P1_gil3|appraisal\endcsname{300}
\expandafter\def\csname cvd@g2.TPR_lagcomp|audioseal_streaming|P1_gil3|appraisal\endcsname{300}
\expandafter\def\csname cv@g2.TPR_lagcomp|audioseal_streaming|P1_rand3|appraisal\endcsname{1}
\expandafter\def\csname cvlo@g2.TPR_lagcomp|audioseal_streaming|P1_rand3|appraisal\endcsname{100.0}
\expandafter\def\csname cvhi@g2.TPR_lagcomp|audioseal_streaming|P1_rand3|appraisal\endcsname{100.0}
\expandafter\def\csname cvn@g2.TPR_lagcomp|audioseal_streaming|P1_rand3|appraisal\endcsname{300}
\expandafter\def\csname cvd@g2.TPR_lagcomp|audioseal_streaming|P1_rand3|appraisal\endcsname{300}
\expandafter\def\csname cv@g2.TPR_lagcomp|audioseal_streaming|P3_gil3|appraisal\endcsname{0}
\expandafter\def\csname cvlo@g2.TPR_lagcomp|audioseal_streaming|P3_gil3|appraisal\endcsname{0.0}
\expandafter\def\csname cvhi@g2.TPR_lagcomp|audioseal_streaming|P3_gil3|appraisal\endcsname{0.0}
\expandafter\def\csname cvn@g2.TPR_lagcomp|audioseal_streaming|P3_gil3|appraisal\endcsname{0}
\expandafter\def\csname cvd@g2.TPR_lagcomp|audioseal_streaming|P3_gil3|appraisal\endcsname{300}
\expandafter\def\csname cv@g2.TPR_lagcomp|audioseal_streaming|P3_rand3|appraisal\endcsname{0}
\expandafter\def\csname cvlo@g2.TPR_lagcomp|audioseal_streaming|P3_rand3|appraisal\endcsname{0.0}
\expandafter\def\csname cvhi@g2.TPR_lagcomp|audioseal_streaming|P3_rand3|appraisal\endcsname{0.0}
\expandafter\def\csname cvn@g2.TPR_lagcomp|audioseal_streaming|P3_rand3|appraisal\endcsname{0}
\expandafter\def\csname cvd@g2.TPR_lagcomp|audioseal_streaming|P3_rand3|appraisal\endcsname{300}
\expandafter\def\csname cv@g2.TPR_lagcomp|audioseal_streaming|WB660|appraisal\endcsname{0}
\expandafter\def\csname cvlo@g2.TPR_lagcomp|audioseal_streaming|WB660|appraisal\endcsname{0.0}
\expandafter\def\csname cvhi@g2.TPR_lagcomp|audioseal_streaming|WB660|appraisal\endcsname{0.0}
\expandafter\def\csname cvn@g2.TPR_lagcomp|audioseal_streaming|WB660|appraisal\endcsname{0}
\expandafter\def\csname cvd@g2.TPR_lagcomp|audioseal_streaming|WB660|appraisal\endcsname{300}
\expandafter\def\csname cv@g2.TPR_lagcomp|audioseal_streaming|WB885|appraisal\endcsname{0}
\expandafter\def\csname cvlo@g2.TPR_lagcomp|audioseal_streaming|WB885|appraisal\endcsname{0.0}
\expandafter\def\csname cvhi@g2.TPR_lagcomp|audioseal_streaming|WB885|appraisal\endcsname{0.0}
\expandafter\def\csname cvn@g2.TPR_lagcomp|audioseal_streaming|WB885|appraisal\endcsname{0}
\expandafter\def\csname cvd@g2.TPR_lagcomp|audioseal_streaming|WB885|appraisal\endcsname{300}
\expandafter\def\csname cv@g2.drop|audioseal_base_a0.5|AP_g722_WB1265\endcsname{100.0}
\expandafter\def\csname cvlo@g2.drop|audioseal_base_a0.5|AP_g722_WB1265\endcsname{100.0}
\expandafter\def\csname cvhi@g2.drop|audioseal_base_a0.5|AP_g722_WB1265\endcsname{100.0}
\expandafter\def\csname cvd@g2.drop|audioseal_base_a0.5|AP_g722_WB1265\endcsname{300}
\expandafter\def\csname cv@g2.drop|audioseal_base_a0.5|AP_opus16\endcsname{100.0}
\expandafter\def\csname cvlo@g2.drop|audioseal_base_a0.5|AP_opus16\endcsname{100.0}
\expandafter\def\csname cvhi@g2.drop|audioseal_base_a0.5|AP_opus16\endcsname{100.0}
\expandafter\def\csname cvd@g2.drop|audioseal_base_a0.5|AP_opus16\endcsname{300}
\expandafter\def\csname cv@g2.drop|audioseal_base_a0.5|CA_jbm10\endcsname{100.0}
\expandafter\def\csname cvlo@g2.drop|audioseal_base_a0.5|CA_jbm10\endcsname{100.0}
\expandafter\def\csname cvhi@g2.drop|audioseal_base_a0.5|CA_jbm10\endcsname{100.0}
\expandafter\def\csname cvd@g2.drop|audioseal_base_a0.5|CA_jbm10\endcsname{300}
\expandafter\def\csname cv@g2.drop|audioseal_base_a0.5|CA_jbm5\endcsname{99.7}
\expandafter\def\csname cvlo@g2.drop|audioseal_base_a0.5|CA_jbm5\endcsname{99.0}
\expandafter\def\csname cvhi@g2.drop|audioseal_base_a0.5|CA_jbm5\endcsname{100.0}
\expandafter\def\csname cvd@g2.drop|audioseal_base_a0.5|CA_jbm5\endcsname{300}
\expandafter\def\csname cv@g2.drop|audioseal_base_a0.5|EVS_CA132\endcsname{100.0}
\expandafter\def\csname cvlo@g2.drop|audioseal_base_a0.5|EVS_CA132\endcsname{100.0}
\expandafter\def\csname cvhi@g2.drop|audioseal_base_a0.5|EVS_CA132\endcsname{100.0}
\expandafter\def\csname cvd@g2.drop|audioseal_base_a0.5|EVS_CA132\endcsname{300}
\expandafter\def\csname cv@g2.drop|audioseal_base_a0.5|EVS_IO1265\endcsname{99.7}
\expandafter\def\csname cvlo@g2.drop|audioseal_base_a0.5|EVS_IO1265\endcsname{99.0}
\expandafter\def\csname cvhi@g2.drop|audioseal_base_a0.5|EVS_IO1265\endcsname{100.0}
\expandafter\def\csname cvd@g2.drop|audioseal_base_a0.5|EVS_IO1265\endcsname{300}
\expandafter\def\csname cv@g2.drop|audioseal_base_a0.5|EVS_SWB132\endcsname{100.0}
\expandafter\def\csname cvlo@g2.drop|audioseal_base_a0.5|EVS_SWB132\endcsname{100.0}
\expandafter\def\csname cvhi@g2.drop|audioseal_base_a0.5|EVS_SWB132\endcsname{100.0}
\expandafter\def\csname cvd@g2.drop|audioseal_base_a0.5|EVS_SWB132\endcsname{300}
\expandafter\def\csname cv@g2.drop|audioseal_base_a0.5|EVS_SWB244\endcsname{74.7}
\expandafter\def\csname cvlo@g2.drop|audioseal_base_a0.5|EVS_SWB244\endcsname{69.0}
\expandafter\def\csname cvhi@g2.drop|audioseal_base_a0.5|EVS_SWB244\endcsname{80.0}
\expandafter\def\csname cvd@g2.drop|audioseal_base_a0.5|EVS_SWB244\endcsname{300}
\expandafter\def\csname cv@g2.drop|audioseal_base_a0.5|OP24\endcsname{99.7}
\expandafter\def\csname cvlo@g2.drop|audioseal_base_a0.5|OP24\endcsname{99.0}
\expandafter\def\csname cvhi@g2.drop|audioseal_base_a0.5|OP24\endcsname{100.0}
\expandafter\def\csname cvd@g2.drop|audioseal_base_a0.5|OP24\endcsname{300}
\expandafter\def\csname cv@g2.drop|audioseal_base_a0.5|OP24_rand3\endcsname{99.7}
\expandafter\def\csname cvlo@g2.drop|audioseal_base_a0.5|OP24_rand3\endcsname{99.0}
\expandafter\def\csname cvhi@g2.drop|audioseal_base_a0.5|OP24_rand3\endcsname{100.0}
\expandafter\def\csname cvd@g2.drop|audioseal_base_a0.5|OP24_rand3\endcsname{300}
\expandafter\def\csname cv@g2.drop|audioseal_base_a0.5|OP24_rand3_fec\endcsname{100.0}
\expandafter\def\csname cvlo@g2.drop|audioseal_base_a0.5|OP24_rand3_fec\endcsname{100.0}
\expandafter\def\csname cvhi@g2.drop|audioseal_base_a0.5|OP24_rand3_fec\endcsname{100.0}
\expandafter\def\csname cvd@g2.drop|audioseal_base_a0.5|OP24_rand3_fec\endcsname{300}
\expandafter\def\csname cv@g2.drop|audioseal_base_a0.5|P1_gil3\endcsname{100.0}
\expandafter\def\csname cvlo@g2.drop|audioseal_base_a0.5|P1_gil3\endcsname{100.0}
\expandafter\def\csname cvhi@g2.drop|audioseal_base_a0.5|P1_gil3\endcsname{100.0}
\expandafter\def\csname cvd@g2.drop|audioseal_base_a0.5|P1_gil3\endcsname{300}
\expandafter\def\csname cv@g2.drop|audioseal_base_a0.5|P1_rand3\endcsname{100.0}
\expandafter\def\csname cvlo@g2.drop|audioseal_base_a0.5|P1_rand3\endcsname{100.0}
\expandafter\def\csname cvhi@g2.drop|audioseal_base_a0.5|P1_rand3\endcsname{100.0}
\expandafter\def\csname cvd@g2.drop|audioseal_base_a0.5|P1_rand3\endcsname{300}
\expandafter\def\csname cv@g2.drop|audioseal_base_a0.5|P2_jbm10\endcsname{99.7}
\expandafter\def\csname cvlo@g2.drop|audioseal_base_a0.5|P2_jbm10\endcsname{99.0}
\expandafter\def\csname cvhi@g2.drop|audioseal_base_a0.5|P2_jbm10\endcsname{100.0}
\expandafter\def\csname cvd@g2.drop|audioseal_base_a0.5|P2_jbm10\endcsname{300}
\expandafter\def\csname cv@g2.drop|audioseal_base_a0.5|P2_jbm5\endcsname{99.7}
\expandafter\def\csname cvlo@g2.drop|audioseal_base_a0.5|P2_jbm5\endcsname{99.0}
\expandafter\def\csname cvhi@g2.drop|audioseal_base_a0.5|P2_jbm5\endcsname{100.0}
\expandafter\def\csname cvd@g2.drop|audioseal_base_a0.5|P2_jbm5\endcsname{300}
\expandafter\def\csname cv@g2.drop|audioseal_base_a0.5|WB660\endcsname{100.0}
\expandafter\def\csname cvlo@g2.drop|audioseal_base_a0.5|WB660\endcsname{100.0}
\expandafter\def\csname cvhi@g2.drop|audioseal_base_a0.5|WB660\endcsname{100.0}
\expandafter\def\csname cvd@g2.drop|audioseal_base_a0.5|WB660\endcsname{300}
\expandafter\def\csname cv@g2.drop|audioseal_base_a0.5|WB885\endcsname{100.0}
\expandafter\def\csname cvlo@g2.drop|audioseal_base_a0.5|WB885\endcsname{100.0}
\expandafter\def\csname cvhi@g2.drop|audioseal_base_a0.5|WB885\endcsname{100.0}
\expandafter\def\csname cvd@g2.drop|audioseal_base_a0.5|WB885\endcsname{300}
\expandafter\def\csname cv@g2.drop|audioseal_base|AP_g722_WB1265\endcsname{88.3}
\expandafter\def\csname cvlo@g2.drop|audioseal_base|AP_g722_WB1265\endcsname{84.2}
\expandafter\def\csname cvhi@g2.drop|audioseal_base|AP_g722_WB1265\endcsname{92.1}
\expandafter\def\csname cvd@g2.drop|audioseal_base|AP_g722_WB1265\endcsname{300}
\expandafter\def\csname cv@g2.drop|audioseal_base|AP_opus16\endcsname{66.0}
\expandafter\def\csname cvlo@g2.drop|audioseal_base|AP_opus16\endcsname{60.5}
\expandafter\def\csname cvhi@g2.drop|audioseal_base|AP_opus16\endcsname{71.4}
\expandafter\def\csname cvd@g2.drop|audioseal_base|AP_opus16\endcsname{300}
\expandafter\def\csname cv@g2.drop|audioseal_base|AP_ulaw_G729\endcsname{100.0}
\expandafter\def\csname cvlo@g2.drop|audioseal_base|AP_ulaw_G729\endcsname{100.0}
\expandafter\def\csname cvhi@g2.drop|audioseal_base|AP_ulaw_G729\endcsname{100.0}
\expandafter\def\csname cvd@g2.drop|audioseal_base|AP_ulaw_G729\endcsname{300}
\expandafter\def\csname cv@g2.drop|audioseal_base|AP_ulaw_NB122\endcsname{94.3}
\expandafter\def\csname cvlo@g2.drop|audioseal_base|AP_ulaw_NB122\endcsname{91.3}
\expandafter\def\csname cvhi@g2.drop|audioseal_base|AP_ulaw_NB122\endcsname{97.0}
\expandafter\def\csname cvd@g2.drop|audioseal_base|AP_ulaw_NB122\endcsname{300}
\expandafter\def\csname cv@g2.drop|audioseal_base|AP_ulaw_WB1265\endcsname{97.3}
\expandafter\def\csname cvlo@g2.drop|audioseal_base|AP_ulaw_WB1265\endcsname{95.0}
\expandafter\def\csname cvhi@g2.drop|audioseal_base|AP_ulaw_WB1265\endcsname{99.3}
\expandafter\def\csname cvd@g2.drop|audioseal_base|AP_ulaw_WB1265\endcsname{300}
\expandafter\def\csname cv@g2.drop|audioseal_base|CA_jbm10\endcsname{91.7}
\expandafter\def\csname cvlo@g2.drop|audioseal_base|CA_jbm10\endcsname{87.8}
\expandafter\def\csname cvhi@g2.drop|audioseal_base|CA_jbm10\endcsname{95.1}
\expandafter\def\csname cvd@g2.drop|audioseal_base|CA_jbm10\endcsname{300}
\expandafter\def\csname cv@g2.drop|audioseal_base|CA_jbm5\endcsname{92.0}
\expandafter\def\csname cvlo@g2.drop|audioseal_base|CA_jbm5\endcsname{88.9}
\expandafter\def\csname cvhi@g2.drop|audioseal_base|CA_jbm5\endcsname{95.0}
\expandafter\def\csname cvd@g2.drop|audioseal_base|CA_jbm5\endcsname{300}
\expandafter\def\csname cv@g2.drop|audioseal_base|EVS_CA132\endcsname{79.7}
\expandafter\def\csname cvlo@g2.drop|audioseal_base|EVS_CA132\endcsname{74.3}
\expandafter\def\csname cvhi@g2.drop|audioseal_base|EVS_CA132\endcsname{84.9}
\expandafter\def\csname cvd@g2.drop|audioseal_base|EVS_CA132\endcsname{300}
\expandafter\def\csname cv@g2.drop|audioseal_base|EVS_IO1265\endcsname{23.0}
\expandafter\def\csname cvlo@g2.drop|audioseal_base|EVS_IO1265\endcsname{17.3}
\expandafter\def\csname cvhi@g2.drop|audioseal_base|EVS_IO1265\endcsname{29.1}
\expandafter\def\csname cvd@g2.drop|audioseal_base|EVS_IO1265\endcsname{300}
\expandafter\def\csname cv@g2.drop|audioseal_base|EVS_SWB132\endcsname{62.0}
\expandafter\def\csname cvlo@g2.drop|audioseal_base|EVS_SWB132\endcsname{55.1}
\expandafter\def\csname cvhi@g2.drop|audioseal_base|EVS_SWB132\endcsname{69.0}
\expandafter\def\csname cvd@g2.drop|audioseal_base|EVS_SWB132\endcsname{300}
\expandafter\def\csname cv@g2.drop|audioseal_base|EVS_SWB244\endcsname{0.3}
\expandafter\def\csname cvlo@g2.drop|audioseal_base|EVS_SWB244\endcsname{0.0}
\expandafter\def\csname cvhi@g2.drop|audioseal_base|EVS_SWB244\endcsname{1.0}
\expandafter\def\csname cvd@g2.drop|audioseal_base|EVS_SWB244\endcsname{300}
\expandafter\def\csname cv@g2.drop|audioseal_base|G729\endcsname{100.0}
\expandafter\def\csname cvlo@g2.drop|audioseal_base|G729\endcsname{100.0}
\expandafter\def\csname cvhi@g2.drop|audioseal_base|G729\endcsname{100.0}
\expandafter\def\csname cvd@g2.drop|audioseal_base|G729\endcsname{300}
\expandafter\def\csname cv@g2.drop|audioseal_base|G729_gil3\endcsname{100.0}
\expandafter\def\csname cvlo@g2.drop|audioseal_base|G729_gil3\endcsname{100.0}
\expandafter\def\csname cvhi@g2.drop|audioseal_base|G729_gil3\endcsname{100.0}
\expandafter\def\csname cvd@g2.drop|audioseal_base|G729_gil3\endcsname{300}
\expandafter\def\csname cv@g2.drop|audioseal_base|G729_rand3\endcsname{100.0}
\expandafter\def\csname cvlo@g2.drop|audioseal_base|G729_rand3\endcsname{100.0}
\expandafter\def\csname cvhi@g2.drop|audioseal_base|G729_rand3\endcsname{100.0}
\expandafter\def\csname cvd@g2.drop|audioseal_base|G729_rand3\endcsname{300}
\expandafter\def\csname cv@g2.drop|audioseal_base|NB475\endcsname{100.0}
\expandafter\def\csname cvlo@g2.drop|audioseal_base|NB475\endcsname{100.0}
\expandafter\def\csname cvhi@g2.drop|audioseal_base|NB475\endcsname{100.0}
\expandafter\def\csname cvd@g2.drop|audioseal_base|NB475\endcsname{300}
\expandafter\def\csname cv@g2.drop|audioseal_base|NB59\endcsname{100.0}
\expandafter\def\csname cvlo@g2.drop|audioseal_base|NB59\endcsname{100.0}
\expandafter\def\csname cvhi@g2.drop|audioseal_base|NB59\endcsname{100.0}
\expandafter\def\csname cvd@g2.drop|audioseal_base|NB59\endcsname{300}
\expandafter\def\csname cv@g2.drop|audioseal_base|NB74\endcsname{100.0}
\expandafter\def\csname cvlo@g2.drop|audioseal_base|NB74\endcsname{100.0}
\expandafter\def\csname cvhi@g2.drop|audioseal_base|NB74\endcsname{100.0}
\expandafter\def\csname cvd@g2.drop|audioseal_base|NB74\endcsname{300}
\expandafter\def\csname cv@g2.drop|audioseal_base|OP24\endcsname{39.7}
\expandafter\def\csname cvlo@g2.drop|audioseal_base|OP24\endcsname{34.3}
\expandafter\def\csname cvhi@g2.drop|audioseal_base|OP24\endcsname{44.5}
\expandafter\def\csname cvd@g2.drop|audioseal_base|OP24\endcsname{300}
\expandafter\def\csname cv@g2.drop|audioseal_base|OP24_rand3\endcsname{43.3}
\expandafter\def\csname cvlo@g2.drop|audioseal_base|OP24_rand3\endcsname{37.9}
\expandafter\def\csname cvhi@g2.drop|audioseal_base|OP24_rand3\endcsname{48.5}
\expandafter\def\csname cvd@g2.drop|audioseal_base|OP24_rand3\endcsname{300}
\expandafter\def\csname cv@g2.drop|audioseal_base|OP24_rand3_fec\endcsname{56.7}
\expandafter\def\csname cvlo@g2.drop|audioseal_base|OP24_rand3_fec\endcsname{51.2}
\expandafter\def\csname cvhi@g2.drop|audioseal_base|OP24_rand3_fec\endcsname{61.8}
\expandafter\def\csname cvd@g2.drop|audioseal_base|OP24_rand3_fec\endcsname{300}
\expandafter\def\csname cv@g2.drop|audioseal_base|P1_gil3\endcsname{97.7}
\expandafter\def\csname cvlo@g2.drop|audioseal_base|P1_gil3\endcsname{96.0}
\expandafter\def\csname cvhi@g2.drop|audioseal_base|P1_gil3\endcsname{99.0}
\expandafter\def\csname cvd@g2.drop|audioseal_base|P1_gil3\endcsname{300}
\expandafter\def\csname cv@g2.drop|audioseal_base|P1_rand3\endcsname{97.7}
\expandafter\def\csname cvlo@g2.drop|audioseal_base|P1_rand3\endcsname{96.0}
\expandafter\def\csname cvhi@g2.drop|audioseal_base|P1_rand3\endcsname{99.0}
\expandafter\def\csname cvd@g2.drop|audioseal_base|P1_rand3\endcsname{300}
\expandafter\def\csname cv@g2.drop|audioseal_base|P2_jbm10\endcsname{81.0}
\expandafter\def\csname cvlo@g2.drop|audioseal_base|P2_jbm10\endcsname{75.2}
\expandafter\def\csname cvhi@g2.drop|audioseal_base|P2_jbm10\endcsname{86.3}
\expandafter\def\csname cvd@g2.drop|audioseal_base|P2_jbm10\endcsname{300}
\expandafter\def\csname cv@g2.drop|audioseal_base|P2_jbm5\endcsname{86.3}
\expandafter\def\csname cvlo@g2.drop|audioseal_base|P2_jbm5\endcsname{81.8}
\expandafter\def\csname cvhi@g2.drop|audioseal_base|P2_jbm5\endcsname{90.5}
\expandafter\def\csname cvd@g2.drop|audioseal_base|P2_jbm5\endcsname{300}
\expandafter\def\csname cv@g2.drop|audioseal_base|P3_gil3\endcsname{96.7}
\expandafter\def\csname cvlo@g2.drop|audioseal_base|P3_gil3\endcsname{94.4}
\expandafter\def\csname cvhi@g2.drop|audioseal_base|P3_gil3\endcsname{98.7}
\expandafter\def\csname cvd@g2.drop|audioseal_base|P3_gil3\endcsname{300}
\expandafter\def\csname cv@g2.drop|audioseal_base|P3_rand3\endcsname{97.0}
\expandafter\def\csname cvlo@g2.drop|audioseal_base|P3_rand3\endcsname{95.0}
\expandafter\def\csname cvhi@g2.drop|audioseal_base|P3_rand3\endcsname{99.0}
\expandafter\def\csname cvd@g2.drop|audioseal_base|P3_rand3\endcsname{300}
\expandafter\def\csname cv@g2.drop|audioseal_base|WB660\endcsname{99.7}
\expandafter\def\csname cvlo@g2.drop|audioseal_base|WB660\endcsname{99.0}
\expandafter\def\csname cvhi@g2.drop|audioseal_base|WB660\endcsname{100.0}
\expandafter\def\csname cvd@g2.drop|audioseal_base|WB660\endcsname{300}
\expandafter\def\csname cv@g2.drop|audioseal_base|WB885\endcsname{99.3}
\expandafter\def\csname cvlo@g2.drop|audioseal_base|WB885\endcsname{98.3}
\expandafter\def\csname cvhi@g2.drop|audioseal_base|WB885\endcsname{100.0}
\expandafter\def\csname cvd@g2.drop|audioseal_base|WB885\endcsname{300}
\expandafter\def\csname cv@g2.drop|audioseal_streaming_a0.5|AP_g722_WB1265\endcsname{100.0}
\expandafter\def\csname cvlo@g2.drop|audioseal_streaming_a0.5|AP_g722_WB1265\endcsname{100.0}
\expandafter\def\csname cvhi@g2.drop|audioseal_streaming_a0.5|AP_g722_WB1265\endcsname{100.0}
\expandafter\def\csname cvd@g2.drop|audioseal_streaming_a0.5|AP_g722_WB1265\endcsname{300}
\expandafter\def\csname cv@g2.drop|audioseal_streaming_a0.5|AP_opus16\endcsname{100.0}
\expandafter\def\csname cvlo@g2.drop|audioseal_streaming_a0.5|AP_opus16\endcsname{100.0}
\expandafter\def\csname cvhi@g2.drop|audioseal_streaming_a0.5|AP_opus16\endcsname{100.0}
\expandafter\def\csname cvd@g2.drop|audioseal_streaming_a0.5|AP_opus16\endcsname{300}
\expandafter\def\csname cv@g2.drop|audioseal_streaming_a0.5|CA_jbm10\endcsname{93.7}
\expandafter\def\csname cvlo@g2.drop|audioseal_streaming_a0.5|CA_jbm10\endcsname{89.3}
\expandafter\def\csname cvhi@g2.drop|audioseal_streaming_a0.5|CA_jbm10\endcsname{97.3}
\expandafter\def\csname cvd@g2.drop|audioseal_streaming_a0.5|CA_jbm10\endcsname{300}
\expandafter\def\csname cv@g2.drop|audioseal_streaming_a0.5|CA_jbm5\endcsname{96.3}
\expandafter\def\csname cvlo@g2.drop|audioseal_streaming_a0.5|CA_jbm5\endcsname{92.7}
\expandafter\def\csname cvhi@g2.drop|audioseal_streaming_a0.5|CA_jbm5\endcsname{99.0}
\expandafter\def\csname cvd@g2.drop|audioseal_streaming_a0.5|CA_jbm5\endcsname{300}
\expandafter\def\csname cv@g2.drop|audioseal_streaming_a0.5|EVS_CA132\endcsname{100.0}
\expandafter\def\csname cvlo@g2.drop|audioseal_streaming_a0.5|EVS_CA132\endcsname{100.0}
\expandafter\def\csname cvhi@g2.drop|audioseal_streaming_a0.5|EVS_CA132\endcsname{100.0}
\expandafter\def\csname cvd@g2.drop|audioseal_streaming_a0.5|EVS_CA132\endcsname{300}
\expandafter\def\csname cv@g2.drop|audioseal_streaming_a0.5|EVS_IO1265\endcsname{84.0}
\expandafter\def\csname cvlo@g2.drop|audioseal_streaming_a0.5|EVS_IO1265\endcsname{78.3}
\expandafter\def\csname cvhi@g2.drop|audioseal_streaming_a0.5|EVS_IO1265\endcsname{88.9}
\expandafter\def\csname cvd@g2.drop|audioseal_streaming_a0.5|EVS_IO1265\endcsname{300}
\expandafter\def\csname cv@g2.drop|audioseal_streaming_a0.5|EVS_SWB132\endcsname{99.7}
\expandafter\def\csname cvlo@g2.drop|audioseal_streaming_a0.5|EVS_SWB132\endcsname{99.0}
\expandafter\def\csname cvhi@g2.drop|audioseal_streaming_a0.5|EVS_SWB132\endcsname{100.0}
\expandafter\def\csname cvd@g2.drop|audioseal_streaming_a0.5|EVS_SWB132\endcsname{300}
\expandafter\def\csname cv@g2.drop|audioseal_streaming_a0.5|EVS_SWB244\endcsname{4.3}
\expandafter\def\csname cvlo@g2.drop|audioseal_streaming_a0.5|EVS_SWB244\endcsname{2.0}
\expandafter\def\csname cvhi@g2.drop|audioseal_streaming_a0.5|EVS_SWB244\endcsname{7.0}
\expandafter\def\csname cvd@g2.drop|audioseal_streaming_a0.5|EVS_SWB244\endcsname{300}
\expandafter\def\csname cv@g2.drop|audioseal_streaming_a0.5|OP24\endcsname{100.0}
\expandafter\def\csname cvlo@g2.drop|audioseal_streaming_a0.5|OP24\endcsname{100.0}
\expandafter\def\csname cvhi@g2.drop|audioseal_streaming_a0.5|OP24\endcsname{100.0}
\expandafter\def\csname cvd@g2.drop|audioseal_streaming_a0.5|OP24\endcsname{300}
\expandafter\def\csname cv@g2.drop|audioseal_streaming_a0.5|OP24_rand3\endcsname{100.0}
\expandafter\def\csname cvlo@g2.drop|audioseal_streaming_a0.5|OP24_rand3\endcsname{100.0}
\expandafter\def\csname cvhi@g2.drop|audioseal_streaming_a0.5|OP24_rand3\endcsname{100.0}
\expandafter\def\csname cvd@g2.drop|audioseal_streaming_a0.5|OP24_rand3\endcsname{300}
\expandafter\def\csname cv@g2.drop|audioseal_streaming_a0.5|OP24_rand3_fec\endcsname{100.0}
\expandafter\def\csname cvlo@g2.drop|audioseal_streaming_a0.5|OP24_rand3_fec\endcsname{100.0}
\expandafter\def\csname cvhi@g2.drop|audioseal_streaming_a0.5|OP24_rand3_fec\endcsname{100.0}
\expandafter\def\csname cvd@g2.drop|audioseal_streaming_a0.5|OP24_rand3_fec\endcsname{300}
\expandafter\def\csname cv@g2.drop|audioseal_streaming_a0.5|P1_gil3\endcsname{100.0}
\expandafter\def\csname cvlo@g2.drop|audioseal_streaming_a0.5|P1_gil3\endcsname{100.0}
\expandafter\def\csname cvhi@g2.drop|audioseal_streaming_a0.5|P1_gil3\endcsname{100.0}
\expandafter\def\csname cvd@g2.drop|audioseal_streaming_a0.5|P1_gil3\endcsname{300}
\expandafter\def\csname cv@g2.drop|audioseal_streaming_a0.5|P1_rand3\endcsname{100.0}
\expandafter\def\csname cvlo@g2.drop|audioseal_streaming_a0.5|P1_rand3\endcsname{100.0}
\expandafter\def\csname cvhi@g2.drop|audioseal_streaming_a0.5|P1_rand3\endcsname{100.0}
\expandafter\def\csname cvd@g2.drop|audioseal_streaming_a0.5|P1_rand3\endcsname{300}
\expandafter\def\csname cv@g2.drop|audioseal_streaming_a0.5|P2_jbm10\endcsname{84.7}
\expandafter\def\csname cvlo@g2.drop|audioseal_streaming_a0.5|P2_jbm10\endcsname{79.3}
\expandafter\def\csname cvhi@g2.drop|audioseal_streaming_a0.5|P2_jbm10\endcsname{89.9}
\expandafter\def\csname cvd@g2.drop|audioseal_streaming_a0.5|P2_jbm10\endcsname{300}
\expandafter\def\csname cv@g2.drop|audioseal_streaming_a0.5|P2_jbm5\endcsname{89.7}
\expandafter\def\csname cvlo@g2.drop|audioseal_streaming_a0.5|P2_jbm5\endcsname{85.9}
\expandafter\def\csname cvhi@g2.drop|audioseal_streaming_a0.5|P2_jbm5\endcsname{93.4}
\expandafter\def\csname cvd@g2.drop|audioseal_streaming_a0.5|P2_jbm5\endcsname{300}
\expandafter\def\csname cv@g2.drop|audioseal_streaming_a0.5|WB660\endcsname{100.0}
\expandafter\def\csname cvlo@g2.drop|audioseal_streaming_a0.5|WB660\endcsname{100.0}
\expandafter\def\csname cvhi@g2.drop|audioseal_streaming_a0.5|WB660\endcsname{100.0}
\expandafter\def\csname cvd@g2.drop|audioseal_streaming_a0.5|WB660\endcsname{300}
\expandafter\def\csname cv@g2.drop|audioseal_streaming_a0.5|WB885\endcsname{100.0}
\expandafter\def\csname cvlo@g2.drop|audioseal_streaming_a0.5|WB885\endcsname{100.0}
\expandafter\def\csname cvhi@g2.drop|audioseal_streaming_a0.5|WB885\endcsname{100.0}
\expandafter\def\csname cvd@g2.drop|audioseal_streaming_a0.5|WB885\endcsname{300}
\expandafter\def\csname cv@g2.drop|audioseal_streaming|AP_g722_WB1265\endcsname{100.0}
\expandafter\def\csname cvlo@g2.drop|audioseal_streaming|AP_g722_WB1265\endcsname{100.0}
\expandafter\def\csname cvhi@g2.drop|audioseal_streaming|AP_g722_WB1265\endcsname{100.0}
\expandafter\def\csname cvd@g2.drop|audioseal_streaming|AP_g722_WB1265\endcsname{300}
\expandafter\def\csname cv@g2.drop|audioseal_streaming|AP_opus16\endcsname{100.0}
\expandafter\def\csname cvlo@g2.drop|audioseal_streaming|AP_opus16\endcsname{100.0}
\expandafter\def\csname cvhi@g2.drop|audioseal_streaming|AP_opus16\endcsname{100.0}
\expandafter\def\csname cvd@g2.drop|audioseal_streaming|AP_opus16\endcsname{300}
\expandafter\def\csname cv@g2.drop|audioseal_streaming|AP_ulaw_G729\endcsname{0.0}
\expandafter\def\csname cvlo@g2.drop|audioseal_streaming|AP_ulaw_G729\endcsname{0.0}
\expandafter\def\csname cvhi@g2.drop|audioseal_streaming|AP_ulaw_G729\endcsname{0.0}
\expandafter\def\csname cvd@g2.drop|audioseal_streaming|AP_ulaw_G729\endcsname{300}
\expandafter\def\csname cv@g2.drop|audioseal_streaming|AP_ulaw_NB122\endcsname{0.0}
\expandafter\def\csname cvlo@g2.drop|audioseal_streaming|AP_ulaw_NB122\endcsname{0.0}
\expandafter\def\csname cvhi@g2.drop|audioseal_streaming|AP_ulaw_NB122\endcsname{0.0}
\expandafter\def\csname cvd@g2.drop|audioseal_streaming|AP_ulaw_NB122\endcsname{300}
\expandafter\def\csname cv@g2.drop|audioseal_streaming|AP_ulaw_WB1265\endcsname{0.0}
\expandafter\def\csname cvlo@g2.drop|audioseal_streaming|AP_ulaw_WB1265\endcsname{0.0}
\expandafter\def\csname cvhi@g2.drop|audioseal_streaming|AP_ulaw_WB1265\endcsname{0.0}
\expandafter\def\csname cvd@g2.drop|audioseal_streaming|AP_ulaw_WB1265\endcsname{300}
\expandafter\def\csname cv@g2.drop|audioseal_streaming|CA_jbm10\endcsname{81.3}
\expandafter\def\csname cvlo@g2.drop|audioseal_streaming|CA_jbm10\endcsname{75.2}
\expandafter\def\csname cvhi@g2.drop|audioseal_streaming|CA_jbm10\endcsname{86.8}
\expandafter\def\csname cvd@g2.drop|audioseal_streaming|CA_jbm10\endcsname{300}
\expandafter\def\csname cv@g2.drop|audioseal_streaming|CA_jbm5\endcsname{89.0}
\expandafter\def\csname cvlo@g2.drop|audioseal_streaming|CA_jbm5\endcsname{84.0}
\expandafter\def\csname cvhi@g2.drop|audioseal_streaming|CA_jbm5\endcsname{93.3}
\expandafter\def\csname cvd@g2.drop|audioseal_streaming|CA_jbm5\endcsname{300}
\expandafter\def\csname cv@g2.drop|audioseal_streaming|EVS_CA132\endcsname{99.0}
\expandafter\def\csname cvlo@g2.drop|audioseal_streaming|EVS_CA132\endcsname{97.3}
\expandafter\def\csname cvhi@g2.drop|audioseal_streaming|EVS_CA132\endcsname{100.0}
\expandafter\def\csname cvd@g2.drop|audioseal_streaming|EVS_CA132\endcsname{300}
\expandafter\def\csname cv@g2.drop|audioseal_streaming|EVS_IO1265\endcsname{0.7}
\expandafter\def\csname cvlo@g2.drop|audioseal_streaming|EVS_IO1265\endcsname{0.0}
\expandafter\def\csname cvhi@g2.drop|audioseal_streaming|EVS_IO1265\endcsname{1.7}
\expandafter\def\csname cvd@g2.drop|audioseal_streaming|EVS_IO1265\endcsname{300}
\expandafter\def\csname cv@g2.drop|audioseal_streaming|EVS_SWB132\endcsname{87.0}
\expandafter\def\csname cvlo@g2.drop|audioseal_streaming|EVS_SWB132\endcsname{82.4}
\expandafter\def\csname cvhi@g2.drop|audioseal_streaming|EVS_SWB132\endcsname{91.2}
\expandafter\def\csname cvd@g2.drop|audioseal_streaming|EVS_SWB132\endcsname{300}
\expandafter\def\csname cv@g2.drop|audioseal_streaming|EVS_SWB244\endcsname{0.0}
\expandafter\def\csname cvlo@g2.drop|audioseal_streaming|EVS_SWB244\endcsname{0.0}
\expandafter\def\csname cvhi@g2.drop|audioseal_streaming|EVS_SWB244\endcsname{0.0}
\expandafter\def\csname cvd@g2.drop|audioseal_streaming|EVS_SWB244\endcsname{300}
\expandafter\def\csname cv@g2.drop|audioseal_streaming|G729\endcsname{0.0}
\expandafter\def\csname cvlo@g2.drop|audioseal_streaming|G729\endcsname{0.0}
\expandafter\def\csname cvhi@g2.drop|audioseal_streaming|G729\endcsname{0.0}
\expandafter\def\csname cvd@g2.drop|audioseal_streaming|G729\endcsname{300}
\expandafter\def\csname cv@g2.drop|audioseal_streaming|G729_gil3\endcsname{0.0}
\expandafter\def\csname cvlo@g2.drop|audioseal_streaming|G729_gil3\endcsname{0.0}
\expandafter\def\csname cvhi@g2.drop|audioseal_streaming|G729_gil3\endcsname{0.0}
\expandafter\def\csname cvd@g2.drop|audioseal_streaming|G729_gil3\endcsname{300}
\expandafter\def\csname cv@g2.drop|audioseal_streaming|G729_rand3\endcsname{0.0}
\expandafter\def\csname cvlo@g2.drop|audioseal_streaming|G729_rand3\endcsname{0.0}
\expandafter\def\csname cvhi@g2.drop|audioseal_streaming|G729_rand3\endcsname{0.0}
\expandafter\def\csname cvd@g2.drop|audioseal_streaming|G729_rand3\endcsname{300}
\expandafter\def\csname cv@g2.drop|audioseal_streaming|NB475\endcsname{0.0}
\expandafter\def\csname cvlo@g2.drop|audioseal_streaming|NB475\endcsname{0.0}
\expandafter\def\csname cvhi@g2.drop|audioseal_streaming|NB475\endcsname{0.0}
\expandafter\def\csname cvd@g2.drop|audioseal_streaming|NB475\endcsname{300}
\expandafter\def\csname cv@g2.drop|audioseal_streaming|NB59\endcsname{0.0}
\expandafter\def\csname cvlo@g2.drop|audioseal_streaming|NB59\endcsname{0.0}
\expandafter\def\csname cvhi@g2.drop|audioseal_streaming|NB59\endcsname{0.0}
\expandafter\def\csname cvd@g2.drop|audioseal_streaming|NB59\endcsname{300}
\expandafter\def\csname cv@g2.drop|audioseal_streaming|NB74\endcsname{0.0}
\expandafter\def\csname cvlo@g2.drop|audioseal_streaming|NB74\endcsname{0.0}
\expandafter\def\csname cvhi@g2.drop|audioseal_streaming|NB74\endcsname{0.0}
\expandafter\def\csname cvd@g2.drop|audioseal_streaming|NB74\endcsname{300}
\expandafter\def\csname cv@g2.drop|audioseal_streaming|OP24\endcsname{80.3}
\expandafter\def\csname cvlo@g2.drop|audioseal_streaming|OP24\endcsname{75.0}
\expandafter\def\csname cvhi@g2.drop|audioseal_streaming|OP24\endcsname{85.1}
\expandafter\def\csname cvd@g2.drop|audioseal_streaming|OP24\endcsname{300}
\expandafter\def\csname cv@g2.drop|audioseal_streaming|OP24_rand3\endcsname{82.0}
\expandafter\def\csname cvlo@g2.drop|audioseal_streaming|OP24_rand3\endcsname{76.3}
\expandafter\def\csname cvhi@g2.drop|audioseal_streaming|OP24_rand3\endcsname{87.0}
\expandafter\def\csname cvd@g2.drop|audioseal_streaming|OP24_rand3\endcsname{300}
\expandafter\def\csname cv@g2.drop|audioseal_streaming|OP24_rand3_fec\endcsname{99.7}
\expandafter\def\csname cvlo@g2.drop|audioseal_streaming|OP24_rand3_fec\endcsname{99.0}
\expandafter\def\csname cvhi@g2.drop|audioseal_streaming|OP24_rand3_fec\endcsname{100.0}
\expandafter\def\csname cvd@g2.drop|audioseal_streaming|OP24_rand3_fec\endcsname{300}
\expandafter\def\csname cv@g2.drop|audioseal_streaming|P1_gil3\endcsname{100.0}
\expandafter\def\csname cvlo@g2.drop|audioseal_streaming|P1_gil3\endcsname{100.0}
\expandafter\def\csname cvhi@g2.drop|audioseal_streaming|P1_gil3\endcsname{100.0}
\expandafter\def\csname cvd@g2.drop|audioseal_streaming|P1_gil3\endcsname{300}
\expandafter\def\csname cv@g2.drop|audioseal_streaming|P1_rand3\endcsname{100.0}
\expandafter\def\csname cvlo@g2.drop|audioseal_streaming|P1_rand3\endcsname{100.0}
\expandafter\def\csname cvhi@g2.drop|audioseal_streaming|P1_rand3\endcsname{100.0}
\expandafter\def\csname cvd@g2.drop|audioseal_streaming|P1_rand3\endcsname{300}
\expandafter\def\csname cv@g2.drop|audioseal_streaming|P2_jbm10\endcsname{26.0}
\expandafter\def\csname cvlo@g2.drop|audioseal_streaming|P2_jbm10\endcsname{20.8}
\expandafter\def\csname cvhi@g2.drop|audioseal_streaming|P2_jbm10\endcsname{31.2}
\expandafter\def\csname cvd@g2.drop|audioseal_streaming|P2_jbm10\endcsname{300}
\expandafter\def\csname cv@g2.drop|audioseal_streaming|P2_jbm5\endcsname{45.0}
\expandafter\def\csname cvlo@g2.drop|audioseal_streaming|P2_jbm5\endcsname{39.5}
\expandafter\def\csname cvhi@g2.drop|audioseal_streaming|P2_jbm5\endcsname{50.8}
\expandafter\def\csname cvd@g2.drop|audioseal_streaming|P2_jbm5\endcsname{300}
\expandafter\def\csname cv@g2.drop|audioseal_streaming|P3_gil3\endcsname{0.0}
\expandafter\def\csname cvlo@g2.drop|audioseal_streaming|P3_gil3\endcsname{0.0}
\expandafter\def\csname cvhi@g2.drop|audioseal_streaming|P3_gil3\endcsname{0.0}
\expandafter\def\csname cvd@g2.drop|audioseal_streaming|P3_gil3\endcsname{300}
\expandafter\def\csname cv@g2.drop|audioseal_streaming|P3_rand3\endcsname{0.0}
\expandafter\def\csname cvlo@g2.drop|audioseal_streaming|P3_rand3\endcsname{0.0}
\expandafter\def\csname cvhi@g2.drop|audioseal_streaming|P3_rand3\endcsname{0.0}
\expandafter\def\csname cvd@g2.drop|audioseal_streaming|P3_rand3\endcsname{300}
\expandafter\def\csname cv@g2.drop|audioseal_streaming|WB660\endcsname{100.0}
\expandafter\def\csname cvlo@g2.drop|audioseal_streaming|WB660\endcsname{100.0}
\expandafter\def\csname cvhi@g2.drop|audioseal_streaming|WB660\endcsname{100.0}
\expandafter\def\csname cvd@g2.drop|audioseal_streaming|WB660\endcsname{300}
\expandafter\def\csname cv@g2.drop|audioseal_streaming|WB885\endcsname{100.0}
\expandafter\def\csname cvlo@g2.drop|audioseal_streaming|WB885\endcsname{100.0}
\expandafter\def\csname cvhi@g2.drop|audioseal_streaming|WB885\endcsname{100.0}
\expandafter\def\csname cvd@g2.drop|audioseal_streaming|WB885\endcsname{300}
\expandafter\def\csname cv@g2.drop|aware_tol9|AP_g722_WB1265\endcsname{63.7}
\expandafter\def\csname cvlo@g2.drop|aware_tol9|AP_g722_WB1265\endcsname{57.7}
\expandafter\def\csname cvhi@g2.drop|aware_tol9|AP_g722_WB1265\endcsname{69.7}
\expandafter\def\csname cvd@g2.drop|aware_tol9|AP_g722_WB1265\endcsname{300}
\expandafter\def\csname cv@g2.drop|aware_tol9|AP_opus16\endcsname{27.7}
\expandafter\def\csname cvlo@g2.drop|aware_tol9|AP_opus16\endcsname{22.4}
\expandafter\def\csname cvhi@g2.drop|aware_tol9|AP_opus16\endcsname{32.8}
\expandafter\def\csname cvd@g2.drop|aware_tol9|AP_opus16\endcsname{300}
\expandafter\def\csname cv@g2.drop|aware_tol9|CA_jbm10\endcsname{95.7}
\expandafter\def\csname cvlo@g2.drop|aware_tol9|CA_jbm10\endcsname{93.0}
\expandafter\def\csname cvhi@g2.drop|aware_tol9|CA_jbm10\endcsname{98.0}
\expandafter\def\csname cvd@g2.drop|aware_tol9|CA_jbm10\endcsname{300}
\expandafter\def\csname cv@g2.drop|aware_tol9|CA_jbm5\endcsname{93.7}
\expandafter\def\csname cvlo@g2.drop|aware_tol9|CA_jbm5\endcsname{90.6}
\expandafter\def\csname cvhi@g2.drop|aware_tol9|CA_jbm5\endcsname{96.4}
\expandafter\def\csname cvd@g2.drop|aware_tol9|CA_jbm5\endcsname{300}
\expandafter\def\csname cv@g2.drop|aware_tol9|EVS_CA132\endcsname{90.0}
\expandafter\def\csname cvlo@g2.drop|aware_tol9|EVS_CA132\endcsname{85.9}
\expandafter\def\csname cvhi@g2.drop|aware_tol9|EVS_CA132\endcsname{93.7}
\expandafter\def\csname cvd@g2.drop|aware_tol9|EVS_CA132\endcsname{300}
\expandafter\def\csname cv@g2.drop|aware_tol9|EVS_IO1265\endcsname{54.7}
\expandafter\def\csname cvlo@g2.drop|aware_tol9|EVS_IO1265\endcsname{48.5}
\expandafter\def\csname cvhi@g2.drop|aware_tol9|EVS_IO1265\endcsname{60.8}
\expandafter\def\csname cvd@g2.drop|aware_tol9|EVS_IO1265\endcsname{300}
\expandafter\def\csname cv@g2.drop|aware_tol9|EVS_SWB132\endcsname{63.3}
\expandafter\def\csname cvlo@g2.drop|aware_tol9|EVS_SWB132\endcsname{56.8}
\expandafter\def\csname cvhi@g2.drop|aware_tol9|EVS_SWB132\endcsname{69.4}
\expandafter\def\csname cvd@g2.drop|aware_tol9|EVS_SWB132\endcsname{300}
\expandafter\def\csname cv@g2.drop|aware_tol9|EVS_SWB244\endcsname{4.0}
\expandafter\def\csname cvlo@g2.drop|aware_tol9|EVS_SWB244\endcsname{2.0}
\expandafter\def\csname cvhi@g2.drop|aware_tol9|EVS_SWB244\endcsname{6.0}
\expandafter\def\csname cvd@g2.drop|aware_tol9|EVS_SWB244\endcsname{300}
\expandafter\def\csname cv@g2.drop|aware_tol9|OP24\endcsname{1.0}
\expandafter\def\csname cvlo@g2.drop|aware_tol9|OP24\endcsname{0.0}
\expandafter\def\csname cvhi@g2.drop|aware_tol9|OP24\endcsname{2.3}
\expandafter\def\csname cvd@g2.drop|aware_tol9|OP24\endcsname{300}
\expandafter\def\csname cv@g2.drop|aware_tol9|OP24_rand3\endcsname{4.0}
\expandafter\def\csname cvlo@g2.drop|aware_tol9|OP24_rand3\endcsname{2.0}
\expandafter\def\csname cvhi@g2.drop|aware_tol9|OP24_rand3\endcsname{6.4}
\expandafter\def\csname cvd@g2.drop|aware_tol9|OP24_rand3\endcsname{300}
\expandafter\def\csname cv@g2.drop|aware_tol9|OP24_rand3_fec\endcsname{20.7}
\expandafter\def\csname cvlo@g2.drop|aware_tol9|OP24_rand3_fec\endcsname{16.4}
\expandafter\def\csname cvhi@g2.drop|aware_tol9|OP24_rand3_fec\endcsname{25.0}
\expandafter\def\csname cvd@g2.drop|aware_tol9|OP24_rand3_fec\endcsname{300}
\expandafter\def\csname cv@g2.drop|aware_tol9|P1_gil3\endcsname{69.7}
\expandafter\def\csname cvlo@g2.drop|aware_tol9|P1_gil3\endcsname{64.3}
\expandafter\def\csname cvhi@g2.drop|aware_tol9|P1_gil3\endcsname{74.9}
\expandafter\def\csname cvd@g2.drop|aware_tol9|P1_gil3\endcsname{300}
\expandafter\def\csname cv@g2.drop|aware_tol9|P1_rand3\endcsname{69.7}
\expandafter\def\csname cvlo@g2.drop|aware_tol9|P1_rand3\endcsname{64.0}
\expandafter\def\csname cvhi@g2.drop|aware_tol9|P1_rand3\endcsname{74.8}
\expandafter\def\csname cvd@g2.drop|aware_tol9|P1_rand3\endcsname{300}
\expandafter\def\csname cv@g2.drop|aware_tol9|P2_jbm10\endcsname{82.0}
\expandafter\def\csname cvlo@g2.drop|aware_tol9|P2_jbm10\endcsname{77.1}
\expandafter\def\csname cvhi@g2.drop|aware_tol9|P2_jbm10\endcsname{86.8}
\expandafter\def\csname cvd@g2.drop|aware_tol9|P2_jbm10\endcsname{300}
\expandafter\def\csname cv@g2.drop|aware_tol9|P2_jbm5\endcsname{79.7}
\expandafter\def\csname cvlo@g2.drop|aware_tol9|P2_jbm5\endcsname{74.7}
\expandafter\def\csname cvhi@g2.drop|aware_tol9|P2_jbm5\endcsname{84.7}
\expandafter\def\csname cvd@g2.drop|aware_tol9|P2_jbm5\endcsname{300}
\expandafter\def\csname cv@g2.drop|aware_tol9|WB660\endcsname{98.0}
\expandafter\def\csname cvlo@g2.drop|aware_tol9|WB660\endcsname{96.3}
\expandafter\def\csname cvhi@g2.drop|aware_tol9|WB660\endcsname{99.3}
\expandafter\def\csname cvd@g2.drop|aware_tol9|WB660\endcsname{300}
\expandafter\def\csname cv@g2.drop|aware_tol9|WB885\endcsname{93.3}
\expandafter\def\csname cvlo@g2.drop|aware_tol9|WB885\endcsname{90.2}
\expandafter\def\csname cvhi@g2.drop|aware_tol9|WB885\endcsname{96.1}
\expandafter\def\csname cvd@g2.drop|aware_tol9|WB885\endcsname{300}
\expandafter\def\csname cv@g2.drop|aware|AP_g722_WB1265\endcsname{19.3}
\expandafter\def\csname cvlo@g2.drop|aware|AP_g722_WB1265\endcsname{15.1}
\expandafter\def\csname cvhi@g2.drop|aware|AP_g722_WB1265\endcsname{23.7}
\expandafter\def\csname cvd@g2.drop|aware|AP_g722_WB1265\endcsname{300}
\expandafter\def\csname cv@g2.drop|aware|AP_opus16\endcsname{1.0}
\expandafter\def\csname cvlo@g2.drop|aware|AP_opus16\endcsname{0.0}
\expandafter\def\csname cvhi@g2.drop|aware|AP_opus16\endcsname{2.3}
\expandafter\def\csname cvd@g2.drop|aware|AP_opus16\endcsname{300}
\expandafter\def\csname cv@g2.drop|aware|AP_ulaw_G729\endcsname{91.0}
\expandafter\def\csname cvlo@g2.drop|aware|AP_ulaw_G729\endcsname{86.8}
\expandafter\def\csname cvhi@g2.drop|aware|AP_ulaw_G729\endcsname{94.7}
\expandafter\def\csname cvd@g2.drop|aware|AP_ulaw_G729\endcsname{300}
\expandafter\def\csname cv@g2.drop|aware|AP_ulaw_NB122\endcsname{25.3}
\expandafter\def\csname cvlo@g2.drop|aware|AP_ulaw_NB122\endcsname{20.1}
\expandafter\def\csname cvhi@g2.drop|aware|AP_ulaw_NB122\endcsname{31.1}
\expandafter\def\csname cvd@g2.drop|aware|AP_ulaw_NB122\endcsname{300}
\expandafter\def\csname cv@g2.drop|aware|AP_ulaw_WB1265\endcsname{15.3}
\expandafter\def\csname cvlo@g2.drop|aware|AP_ulaw_WB1265\endcsname{11.1}
\expandafter\def\csname cvhi@g2.drop|aware|AP_ulaw_WB1265\endcsname{20.0}
\expandafter\def\csname cvd@g2.drop|aware|AP_ulaw_WB1265\endcsname{300}
\expandafter\def\csname cv@g2.drop|aware|CA_jbm10\endcsname{81.3}
\expandafter\def\csname cvlo@g2.drop|aware|CA_jbm10\endcsname{76.5}
\expandafter\def\csname cvhi@g2.drop|aware|CA_jbm10\endcsname{86.0}
\expandafter\def\csname cvd@g2.drop|aware|CA_jbm10\endcsname{300}
\expandafter\def\csname cv@g2.drop|aware|CA_jbm5\endcsname{79.7}
\expandafter\def\csname cvlo@g2.drop|aware|CA_jbm5\endcsname{74.9}
\expandafter\def\csname cvhi@g2.drop|aware|CA_jbm5\endcsname{84.2}
\expandafter\def\csname cvd@g2.drop|aware|CA_jbm5\endcsname{300}
\expandafter\def\csname cv@g2.drop|aware|EVS_CA132\endcsname{65.7}
\expandafter\def\csname cvlo@g2.drop|aware|EVS_CA132\endcsname{60.1}
\expandafter\def\csname cvhi@g2.drop|aware|EVS_CA132\endcsname{71.2}
\expandafter\def\csname cvd@g2.drop|aware|EVS_CA132\endcsname{300}
\expandafter\def\csname cv@g2.drop|aware|EVS_IO1265\endcsname{13.0}
\expandafter\def\csname cvlo@g2.drop|aware|EVS_IO1265\endcsname{9.3}
\expandafter\def\csname cvhi@g2.drop|aware|EVS_IO1265\endcsname{16.9}
\expandafter\def\csname cvd@g2.drop|aware|EVS_IO1265\endcsname{300}
\expandafter\def\csname cv@g2.drop|aware|EVS_SWB132\endcsname{24.7}
\expandafter\def\csname cvlo@g2.drop|aware|EVS_SWB132\endcsname{18.7}
\expandafter\def\csname cvhi@g2.drop|aware|EVS_SWB132\endcsname{30.6}
\expandafter\def\csname cvd@g2.drop|aware|EVS_SWB132\endcsname{300}
\expandafter\def\csname cv@g2.drop|aware|EVS_SWB244\endcsname{0.3}
\expandafter\def\csname cvlo@g2.drop|aware|EVS_SWB244\endcsname{0.0}
\expandafter\def\csname cvhi@g2.drop|aware|EVS_SWB244\endcsname{1.0}
\expandafter\def\csname cvd@g2.drop|aware|EVS_SWB244\endcsname{300}
\expandafter\def\csname cv@g2.drop|aware|G729\endcsname{90.0}
\expandafter\def\csname cvlo@g2.drop|aware|G729\endcsname{86.4}
\expandafter\def\csname cvhi@g2.drop|aware|G729\endcsname{93.6}
\expandafter\def\csname cvd@g2.drop|aware|G729\endcsname{300}
\expandafter\def\csname cv@g2.drop|aware|G729_gil3\endcsname{94.3}
\expandafter\def\csname cvlo@g2.drop|aware|G729_gil3\endcsname{91.5}
\expandafter\def\csname cvhi@g2.drop|aware|G729_gil3\endcsname{97.0}
\expandafter\def\csname cvd@g2.drop|aware|G729_gil3\endcsname{300}
\expandafter\def\csname cv@g2.drop|aware|G729_rand3\endcsname{94.0}
\expandafter\def\csname cvlo@g2.drop|aware|G729_rand3\endcsname{91.1}
\expandafter\def\csname cvhi@g2.drop|aware|G729_rand3\endcsname{96.6}
\expandafter\def\csname cvd@g2.drop|aware|G729_rand3\endcsname{300}
\expandafter\def\csname cv@g2.drop|aware|NB475\endcsname{99.3}
\expandafter\def\csname cvlo@g2.drop|aware|NB475\endcsname{98.3}
\expandafter\def\csname cvhi@g2.drop|aware|NB475\endcsname{100.0}
\expandafter\def\csname cvd@g2.drop|aware|NB475\endcsname{300}
\expandafter\def\csname cv@g2.drop|aware|NB59\endcsname{97.0}
\expandafter\def\csname cvlo@g2.drop|aware|NB59\endcsname{94.7}
\expandafter\def\csname cvhi@g2.drop|aware|NB59\endcsname{99.0}
\expandafter\def\csname cvd@g2.drop|aware|NB59\endcsname{300}
\expandafter\def\csname cv@g2.drop|aware|NB74\endcsname{85.7}
\expandafter\def\csname cvlo@g2.drop|aware|NB74\endcsname{80.9}
\expandafter\def\csname cvhi@g2.drop|aware|NB74\endcsname{90.2}
\expandafter\def\csname cvd@g2.drop|aware|NB74\endcsname{300}
\expandafter\def\csname cv@g2.drop|aware|OP24\endcsname{0.0}
\expandafter\def\csname cvlo@g2.drop|aware|OP24\endcsname{0.0}
\expandafter\def\csname cvhi@g2.drop|aware|OP24\endcsname{0.0}
\expandafter\def\csname cvd@g2.drop|aware|OP24\endcsname{300}
\expandafter\def\csname cv@g2.drop|aware|OP24_rand3\endcsname{0.7}
\expandafter\def\csname cvlo@g2.drop|aware|OP24_rand3\endcsname{0.0}
\expandafter\def\csname cvhi@g2.drop|aware|OP24_rand3\endcsname{1.7}
\expandafter\def\csname cvd@g2.drop|aware|OP24_rand3\endcsname{300}
\expandafter\def\csname cv@g2.drop|aware|OP24_rand3_fec\endcsname{1.3}
\expandafter\def\csname cvlo@g2.drop|aware|OP24_rand3_fec\endcsname{0.3}
\expandafter\def\csname cvhi@g2.drop|aware|OP24_rand3_fec\endcsname{2.7}
\expandafter\def\csname cvd@g2.drop|aware|OP24_rand3_fec\endcsname{300}
\expandafter\def\csname cv@g2.drop|aware|P1_gil3\endcsname{22.0}
\expandafter\def\csname cvlo@g2.drop|aware|P1_gil3\endcsname{17.1}
\expandafter\def\csname cvhi@g2.drop|aware|P1_gil3\endcsname{26.8}
\expandafter\def\csname cvd@g2.drop|aware|P1_gil3\endcsname{300}
\expandafter\def\csname cv@g2.drop|aware|P1_rand3\endcsname{24.0}
\expandafter\def\csname cvlo@g2.drop|aware|P1_rand3\endcsname{19.1}
\expandafter\def\csname cvhi@g2.drop|aware|P1_rand3\endcsname{28.9}
\expandafter\def\csname cvd@g2.drop|aware|P1_rand3\endcsname{300}
\expandafter\def\csname cv@g2.drop|aware|P2_jbm10\endcsname{46.7}
\expandafter\def\csname cvlo@g2.drop|aware|P2_jbm10\endcsname{40.0}
\expandafter\def\csname cvhi@g2.drop|aware|P2_jbm10\endcsname{53.9}
\expandafter\def\csname cvd@g2.drop|aware|P2_jbm10\endcsname{300}
\expandafter\def\csname cv@g2.drop|aware|P2_jbm5\endcsname{41.0}
\expandafter\def\csname cvlo@g2.drop|aware|P2_jbm5\endcsname{35.0}
\expandafter\def\csname cvhi@g2.drop|aware|P2_jbm5\endcsname{47.2}
\expandafter\def\csname cvd@g2.drop|aware|P2_jbm5\endcsname{300}
\expandafter\def\csname cv@g2.drop|aware|P3_gil3\endcsname{30.3}
\expandafter\def\csname cvlo@g2.drop|aware|P3_gil3\endcsname{24.5}
\expandafter\def\csname cvhi@g2.drop|aware|P3_gil3\endcsname{36.5}
\expandafter\def\csname cvd@g2.drop|aware|P3_gil3\endcsname{300}
\expandafter\def\csname cv@g2.drop|aware|P3_rand3\endcsname{32.0}
\expandafter\def\csname cvlo@g2.drop|aware|P3_rand3\endcsname{26.1}
\expandafter\def\csname cvhi@g2.drop|aware|P3_rand3\endcsname{38.0}
\expandafter\def\csname cvd@g2.drop|aware|P3_rand3\endcsname{300}
\expandafter\def\csname cv@g2.drop|aware|WB660\endcsname{95.7}
\expandafter\def\csname cvlo@g2.drop|aware|WB660\endcsname{92.7}
\expandafter\def\csname cvhi@g2.drop|aware|WB660\endcsname{98.0}
\expandafter\def\csname cvd@g2.drop|aware|WB660\endcsname{300}
\expandafter\def\csname cv@g2.drop|aware|WB885\endcsname{69.7}
\expandafter\def\csname cvlo@g2.drop|aware|WB885\endcsname{63.5}
\expandafter\def\csname cvhi@g2.drop|aware|WB885\endcsname{75.6}
\expandafter\def\csname cvd@g2.drop|aware|WB885\endcsname{300}
\expandafter\def\csname cv@g2.drop|craw|AP_g722_WB1265\endcsname{0.0}
\expandafter\def\csname cvlo@g2.drop|craw|AP_g722_WB1265\endcsname{0.0}
\expandafter\def\csname cvhi@g2.drop|craw|AP_g722_WB1265\endcsname{0.0}
\expandafter\def\csname cvd@g2.drop|craw|AP_g722_WB1265\endcsname{300}
\expandafter\def\csname cv@g2.drop|craw|AP_opus16\endcsname{0.0}
\expandafter\def\csname cvlo@g2.drop|craw|AP_opus16\endcsname{0.0}
\expandafter\def\csname cvhi@g2.drop|craw|AP_opus16\endcsname{0.0}
\expandafter\def\csname cvd@g2.drop|craw|AP_opus16\endcsname{300}
\expandafter\def\csname cv@g2.drop|craw|AP_ulaw_G729\endcsname{3.7}
\expandafter\def\csname cvlo@g2.drop|craw|AP_ulaw_G729\endcsname{1.7}
\expandafter\def\csname cvhi@g2.drop|craw|AP_ulaw_G729\endcsname{6.3}
\expandafter\def\csname cvd@g2.drop|craw|AP_ulaw_G729\endcsname{300}
\expandafter\def\csname cv@g2.drop|craw|AP_ulaw_NB122\endcsname{0.0}
\expandafter\def\csname cvlo@g2.drop|craw|AP_ulaw_NB122\endcsname{0.0}
\expandafter\def\csname cvhi@g2.drop|craw|AP_ulaw_NB122\endcsname{0.0}
\expandafter\def\csname cvd@g2.drop|craw|AP_ulaw_NB122\endcsname{300}
\expandafter\def\csname cv@g2.drop|craw|AP_ulaw_WB1265\endcsname{0.7}
\expandafter\def\csname cvlo@g2.drop|craw|AP_ulaw_WB1265\endcsname{0.0}
\expandafter\def\csname cvhi@g2.drop|craw|AP_ulaw_WB1265\endcsname{1.7}
\expandafter\def\csname cvd@g2.drop|craw|AP_ulaw_WB1265\endcsname{300}
\expandafter\def\csname cv@g2.drop|craw|CA_jbm10\endcsname{0.3}
\expandafter\def\csname cvlo@g2.drop|craw|CA_jbm10\endcsname{0.0}
\expandafter\def\csname cvhi@g2.drop|craw|CA_jbm10\endcsname{1.0}
\expandafter\def\csname cvd@g2.drop|craw|CA_jbm10\endcsname{300}
\expandafter\def\csname cv@g2.drop|craw|CA_jbm5\endcsname{0.0}
\expandafter\def\csname cvlo@g2.drop|craw|CA_jbm5\endcsname{0.0}
\expandafter\def\csname cvhi@g2.drop|craw|CA_jbm5\endcsname{0.0}
\expandafter\def\csname cvd@g2.drop|craw|CA_jbm5\endcsname{300}
\expandafter\def\csname cv@g2.drop|craw|EVS_CA132\endcsname{0.0}
\expandafter\def\csname cvlo@g2.drop|craw|EVS_CA132\endcsname{0.0}
\expandafter\def\csname cvhi@g2.drop|craw|EVS_CA132\endcsname{0.0}
\expandafter\def\csname cvd@g2.drop|craw|EVS_CA132\endcsname{300}
\expandafter\def\csname cv@g2.drop|craw|EVS_IO1265\endcsname{0.0}
\expandafter\def\csname cvlo@g2.drop|craw|EVS_IO1265\endcsname{0.0}
\expandafter\def\csname cvhi@g2.drop|craw|EVS_IO1265\endcsname{0.0}
\expandafter\def\csname cvd@g2.drop|craw|EVS_IO1265\endcsname{300}
\expandafter\def\csname cv@g2.drop|craw|EVS_SWB132\endcsname{0.0}
\expandafter\def\csname cvlo@g2.drop|craw|EVS_SWB132\endcsname{0.0}
\expandafter\def\csname cvhi@g2.drop|craw|EVS_SWB132\endcsname{0.0}
\expandafter\def\csname cvd@g2.drop|craw|EVS_SWB132\endcsname{300}
\expandafter\def\csname cv@g2.drop|craw|EVS_SWB244\endcsname{0.0}
\expandafter\def\csname cvlo@g2.drop|craw|EVS_SWB244\endcsname{0.0}
\expandafter\def\csname cvhi@g2.drop|craw|EVS_SWB244\endcsname{0.0}
\expandafter\def\csname cvd@g2.drop|craw|EVS_SWB244\endcsname{300}
\expandafter\def\csname cv@g2.drop|craw|G729\endcsname{3.3}
\expandafter\def\csname cvlo@g2.drop|craw|G729\endcsname{1.3}
\expandafter\def\csname cvhi@g2.drop|craw|G729\endcsname{6.0}
\expandafter\def\csname cvd@g2.drop|craw|G729\endcsname{300}
\expandafter\def\csname cv@g2.drop|craw|G729_gil3\endcsname{4.0}
\expandafter\def\csname cvlo@g2.drop|craw|G729_gil3\endcsname{1.7}
\expandafter\def\csname cvhi@g2.drop|craw|G729_gil3\endcsname{6.8}
\expandafter\def\csname cvd@g2.drop|craw|G729_gil3\endcsname{300}
\expandafter\def\csname cv@g2.drop|craw|G729_rand3\endcsname{6.3}
\expandafter\def\csname cvlo@g2.drop|craw|G729_rand3\endcsname{3.4}
\expandafter\def\csname cvhi@g2.drop|craw|G729_rand3\endcsname{9.5}
\expandafter\def\csname cvd@g2.drop|craw|G729_rand3\endcsname{300}
\expandafter\def\csname cv@g2.drop|craw|NB475\endcsname{24.7}
\expandafter\def\csname cvlo@g2.drop|craw|NB475\endcsname{18.4}
\expandafter\def\csname cvhi@g2.drop|craw|NB475\endcsname{31.2}
\expandafter\def\csname cvd@g2.drop|craw|NB475\endcsname{300}
\expandafter\def\csname cv@g2.drop|craw|NB59\endcsname{12.7}
\expandafter\def\csname cvlo@g2.drop|craw|NB59\endcsname{8.4}
\expandafter\def\csname cvhi@g2.drop|craw|NB59\endcsname{17.6}
\expandafter\def\csname cvd@g2.drop|craw|NB59\endcsname{300}
\expandafter\def\csname cv@g2.drop|craw|NB74\endcsname{3.3}
\expandafter\def\csname cvlo@g2.drop|craw|NB74\endcsname{1.3}
\expandafter\def\csname cvhi@g2.drop|craw|NB74\endcsname{6.0}
\expandafter\def\csname cvd@g2.drop|craw|NB74\endcsname{300}
\expandafter\def\csname cv@g2.drop|craw|OP24\endcsname{0.0}
\expandafter\def\csname cvlo@g2.drop|craw|OP24\endcsname{0.0}
\expandafter\def\csname cvhi@g2.drop|craw|OP24\endcsname{0.0}
\expandafter\def\csname cvd@g2.drop|craw|OP24\endcsname{300}
\expandafter\def\csname cv@g2.drop|craw|OP24_rand3\endcsname{0.0}
\expandafter\def\csname cvlo@g2.drop|craw|OP24_rand3\endcsname{0.0}
\expandafter\def\csname cvhi@g2.drop|craw|OP24_rand3\endcsname{0.0}
\expandafter\def\csname cvd@g2.drop|craw|OP24_rand3\endcsname{300}
\expandafter\def\csname cv@g2.drop|craw|OP24_rand3_fec\endcsname{0.0}
\expandafter\def\csname cvlo@g2.drop|craw|OP24_rand3_fec\endcsname{0.0}
\expandafter\def\csname cvhi@g2.drop|craw|OP24_rand3_fec\endcsname{0.0}
\expandafter\def\csname cvd@g2.drop|craw|OP24_rand3_fec\endcsname{300}
\expandafter\def\csname cv@g2.drop|craw|P1_gil3\endcsname{0.0}
\expandafter\def\csname cvlo@g2.drop|craw|P1_gil3\endcsname{0.0}
\expandafter\def\csname cvhi@g2.drop|craw|P1_gil3\endcsname{0.0}
\expandafter\def\csname cvd@g2.drop|craw|P1_gil3\endcsname{300}
\expandafter\def\csname cv@g2.drop|craw|P1_rand3\endcsname{0.0}
\expandafter\def\csname cvlo@g2.drop|craw|P1_rand3\endcsname{0.0}
\expandafter\def\csname cvhi@g2.drop|craw|P1_rand3\endcsname{0.0}
\expandafter\def\csname cvd@g2.drop|craw|P1_rand3\endcsname{300}
\expandafter\def\csname cv@g2.drop|craw|P2_jbm10\endcsname{0.3}
\expandafter\def\csname cvlo@g2.drop|craw|P2_jbm10\endcsname{0.0}
\expandafter\def\csname cvhi@g2.drop|craw|P2_jbm10\endcsname{1.0}
\expandafter\def\csname cvd@g2.drop|craw|P2_jbm10\endcsname{300}
\expandafter\def\csname cv@g2.drop|craw|P2_jbm5\endcsname{0.0}
\expandafter\def\csname cvlo@g2.drop|craw|P2_jbm5\endcsname{0.0}
\expandafter\def\csname cvhi@g2.drop|craw|P2_jbm5\endcsname{0.0}
\expandafter\def\csname cvd@g2.drop|craw|P2_jbm5\endcsname{300}
\expandafter\def\csname cv@g2.drop|craw|P3_gil3\endcsname{1.0}
\expandafter\def\csname cvlo@g2.drop|craw|P3_gil3\endcsname{0.0}
\expandafter\def\csname cvhi@g2.drop|craw|P3_gil3\endcsname{2.4}
\expandafter\def\csname cvd@g2.drop|craw|P3_gil3\endcsname{300}
\expandafter\def\csname cv@g2.drop|craw|P3_rand3\endcsname{1.0}
\expandafter\def\csname cvlo@g2.drop|craw|P3_rand3\endcsname{0.0}
\expandafter\def\csname cvhi@g2.drop|craw|P3_rand3\endcsname{2.3}
\expandafter\def\csname cvd@g2.drop|craw|P3_rand3\endcsname{300}
\expandafter\def\csname cv@g2.drop|craw|WB660\endcsname{1.7}
\expandafter\def\csname cvlo@g2.drop|craw|WB660\endcsname{0.3}
\expandafter\def\csname cvhi@g2.drop|craw|WB660\endcsname{3.3}
\expandafter\def\csname cvd@g2.drop|craw|WB660\endcsname{300}
\expandafter\def\csname cv@g2.drop|craw|WB885\endcsname{0.3}
\expandafter\def\csname cvlo@g2.drop|craw|WB885\endcsname{0.0}
\expandafter\def\csname cvhi@g2.drop|craw|WB885\endcsname{1.0}
\expandafter\def\csname cvd@g2.drop|craw|WB885\endcsname{300}
\expandafter\def\csname cv@g2.drop|perth|AP_g722_WB1265\endcsname{4.0}
\expandafter\def\csname cvlo@g2.drop|perth|AP_g722_WB1265\endcsname{1.4}
\expandafter\def\csname cvhi@g2.drop|perth|AP_g722_WB1265\endcsname{7.0}
\expandafter\def\csname cvd@g2.drop|perth|AP_g722_WB1265\endcsname{300}
\expandafter\def\csname cv@g2.drop|perth|AP_opus16\endcsname{0.3}
\expandafter\def\csname cvlo@g2.drop|perth|AP_opus16\endcsname{0.0}
\expandafter\def\csname cvhi@g2.drop|perth|AP_opus16\endcsname{1.0}
\expandafter\def\csname cvd@g2.drop|perth|AP_opus16\endcsname{300}
\expandafter\def\csname cv@g2.drop|perth|AP_ulaw_G729\endcsname{14.0}
\expandafter\def\csname cvlo@g2.drop|perth|AP_ulaw_G729\endcsname{8.9}
\expandafter\def\csname cvhi@g2.drop|perth|AP_ulaw_G729\endcsname{20.1}
\expandafter\def\csname cvd@g2.drop|perth|AP_ulaw_G729\endcsname{300}
\expandafter\def\csname cv@g2.drop|perth|AP_ulaw_NB122\endcsname{16.3}
\expandafter\def\csname cvlo@g2.drop|perth|AP_ulaw_NB122\endcsname{10.5}
\expandafter\def\csname cvhi@g2.drop|perth|AP_ulaw_NB122\endcsname{22.9}
\expandafter\def\csname cvd@g2.drop|perth|AP_ulaw_NB122\endcsname{300}
\expandafter\def\csname cv@g2.drop|perth|AP_ulaw_WB1265\endcsname{4.7}
\expandafter\def\csname cvlo@g2.drop|perth|AP_ulaw_WB1265\endcsname{2.0}
\expandafter\def\csname cvhi@g2.drop|perth|AP_ulaw_WB1265\endcsname{8.0}
\expandafter\def\csname cvd@g2.drop|perth|AP_ulaw_WB1265\endcsname{300}
\expandafter\def\csname cv@g2.drop|perth|CA_jbm10\endcsname{40.3}
\expandafter\def\csname cvlo@g2.drop|perth|CA_jbm10\endcsname{33.1}
\expandafter\def\csname cvhi@g2.drop|perth|CA_jbm10\endcsname{47.9}
\expandafter\def\csname cvd@g2.drop|perth|CA_jbm10\endcsname{300}
\expandafter\def\csname cv@g2.drop|perth|CA_jbm5\endcsname{38.0}
\expandafter\def\csname cvlo@g2.drop|perth|CA_jbm5\endcsname{30.8}
\expandafter\def\csname cvhi@g2.drop|perth|CA_jbm5\endcsname{45.7}
\expandafter\def\csname cvd@g2.drop|perth|CA_jbm5\endcsname{300}
\expandafter\def\csname cv@g2.drop|perth|EVS_CA132\endcsname{25.7}
\expandafter\def\csname cvlo@g2.drop|perth|EVS_CA132\endcsname{19.5}
\expandafter\def\csname cvhi@g2.drop|perth|EVS_CA132\endcsname{32.7}
\expandafter\def\csname cvd@g2.drop|perth|EVS_CA132\endcsname{300}
\expandafter\def\csname cv@g2.drop|perth|EVS_IO1265\endcsname{5.0}
\expandafter\def\csname cvlo@g2.drop|perth|EVS_IO1265\endcsname{2.6}
\expandafter\def\csname cvhi@g2.drop|perth|EVS_IO1265\endcsname{7.7}
\expandafter\def\csname cvd@g2.drop|perth|EVS_IO1265\endcsname{300}
\expandafter\def\csname cv@g2.drop|perth|EVS_SWB132\endcsname{8.7}
\expandafter\def\csname cvlo@g2.drop|perth|EVS_SWB132\endcsname{5.3}
\expandafter\def\csname cvhi@g2.drop|perth|EVS_SWB132\endcsname{12.2}
\expandafter\def\csname cvd@g2.drop|perth|EVS_SWB132\endcsname{300}
\expandafter\def\csname cv@g2.drop|perth|EVS_SWB244\endcsname{0.0}
\expandafter\def\csname cvlo@g2.drop|perth|EVS_SWB244\endcsname{0.0}
\expandafter\def\csname cvhi@g2.drop|perth|EVS_SWB244\endcsname{0.0}
\expandafter\def\csname cvd@g2.drop|perth|EVS_SWB244\endcsname{300}
\expandafter\def\csname cv@g2.drop|perth|G729\endcsname{12.3}
\expandafter\def\csname cvlo@g2.drop|perth|G729\endcsname{7.7}
\expandafter\def\csname cvhi@g2.drop|perth|G729\endcsname{17.4}
\expandafter\def\csname cvd@g2.drop|perth|G729\endcsname{300}
\expandafter\def\csname cv@g2.drop|perth|G729_gil3\endcsname{17.3}
\expandafter\def\csname cvlo@g2.drop|perth|G729_gil3\endcsname{11.3}
\expandafter\def\csname cvhi@g2.drop|perth|G729_gil3\endcsname{24.2}
\expandafter\def\csname cvd@g2.drop|perth|G729_gil3\endcsname{300}
\expandafter\def\csname cv@g2.drop|perth|G729_rand3\endcsname{18.7}
\expandafter\def\csname cvlo@g2.drop|perth|G729_rand3\endcsname{12.6}
\expandafter\def\csname cvhi@g2.drop|perth|G729_rand3\endcsname{25.8}
\expandafter\def\csname cvd@g2.drop|perth|G729_rand3\endcsname{300}
\expandafter\def\csname cv@g2.drop|perth|NB475\endcsname{97.0}
\expandafter\def\csname cvlo@g2.drop|perth|NB475\endcsname{94.7}
\expandafter\def\csname cvhi@g2.drop|perth|NB475\endcsname{99.0}
\expandafter\def\csname cvd@g2.drop|perth|NB475\endcsname{300}
\expandafter\def\csname cv@g2.drop|perth|NB59\endcsname{87.0}
\expandafter\def\csname cvlo@g2.drop|perth|NB59\endcsname{81.3}
\expandafter\def\csname cvhi@g2.drop|perth|NB59\endcsname{92.7}
\expandafter\def\csname cvd@g2.drop|perth|NB59\endcsname{300}
\expandafter\def\csname cv@g2.drop|perth|NB74\endcsname{61.3}
\expandafter\def\csname cvlo@g2.drop|perth|NB74\endcsname{52.5}
\expandafter\def\csname cvhi@g2.drop|perth|NB74\endcsname{70.5}
\expandafter\def\csname cvd@g2.drop|perth|NB74\endcsname{300}
\expandafter\def\csname cv@g2.drop|perth|OP24\endcsname{0.0}
\expandafter\def\csname cvlo@g2.drop|perth|OP24\endcsname{0.0}
\expandafter\def\csname cvhi@g2.drop|perth|OP24\endcsname{0.0}
\expandafter\def\csname cvd@g2.drop|perth|OP24\endcsname{300}
\expandafter\def\csname cv@g2.drop|perth|OP24_rand3\endcsname{0.0}
\expandafter\def\csname cvlo@g2.drop|perth|OP24_rand3\endcsname{0.0}
\expandafter\def\csname cvhi@g2.drop|perth|OP24_rand3\endcsname{0.0}
\expandafter\def\csname cvd@g2.drop|perth|OP24_rand3\endcsname{300}
\expandafter\def\csname cv@g2.drop|perth|OP24_rand3_fec\endcsname{0.3}
\expandafter\def\csname cvlo@g2.drop|perth|OP24_rand3_fec\endcsname{0.0}
\expandafter\def\csname cvhi@g2.drop|perth|OP24_rand3_fec\endcsname{1.0}
\expandafter\def\csname cvd@g2.drop|perth|OP24_rand3_fec\endcsname{300}
\expandafter\def\csname cv@g2.drop|perth|P1_gil3\endcsname{5.0}
\expandafter\def\csname cvlo@g2.drop|perth|P1_gil3\endcsname{2.3}
\expandafter\def\csname cvhi@g2.drop|perth|P1_gil3\endcsname{8.1}
\expandafter\def\csname cvd@g2.drop|perth|P1_gil3\endcsname{300}
\expandafter\def\csname cv@g2.drop|perth|P1_rand3\endcsname{5.7}
\expandafter\def\csname cvlo@g2.drop|perth|P1_rand3\endcsname{3.0}
\expandafter\def\csname cvhi@g2.drop|perth|P1_rand3\endcsname{8.7}
\expandafter\def\csname cvd@g2.drop|perth|P1_rand3\endcsname{300}
\expandafter\def\csname cv@g2.drop|perth|P2_jbm10\endcsname{19.3}
\expandafter\def\csname cvlo@g2.drop|perth|P2_jbm10\endcsname{14.1}
\expandafter\def\csname cvhi@g2.drop|perth|P2_jbm10\endcsname{24.8}
\expandafter\def\csname cvd@g2.drop|perth|P2_jbm10\endcsname{300}
\expandafter\def\csname cv@g2.drop|perth|P2_jbm5\endcsname{16.7}
\expandafter\def\csname cvlo@g2.drop|perth|P2_jbm5\endcsname{11.8}
\expandafter\def\csname cvhi@g2.drop|perth|P2_jbm5\endcsname{21.9}
\expandafter\def\csname cvd@g2.drop|perth|P2_jbm5\endcsname{300}
\expandafter\def\csname cv@g2.drop|perth|P3_gil3\endcsname{18.0}
\expandafter\def\csname cvlo@g2.drop|perth|P3_gil3\endcsname{12.1}
\expandafter\def\csname cvhi@g2.drop|perth|P3_gil3\endcsname{24.5}
\expandafter\def\csname cvd@g2.drop|perth|P3_gil3\endcsname{300}
\expandafter\def\csname cv@g2.drop|perth|P3_rand3\endcsname{19.0}
\expandafter\def\csname cvlo@g2.drop|perth|P3_rand3\endcsname{13.0}
\expandafter\def\csname cvhi@g2.drop|perth|P3_rand3\endcsname{25.5}
\expandafter\def\csname cvd@g2.drop|perth|P3_rand3\endcsname{300}
\expandafter\def\csname cv@g2.drop|perth|WB660\endcsname{78.0}
\expandafter\def\csname cvlo@g2.drop|perth|WB660\endcsname{71.3}
\expandafter\def\csname cvhi@g2.drop|perth|WB660\endcsname{84.3}
\expandafter\def\csname cvd@g2.drop|perth|WB660\endcsname{300}
\expandafter\def\csname cv@g2.drop|perth|WB885\endcsname{23.3}
\expandafter\def\csname cvlo@g2.drop|perth|WB885\endcsname{16.5}
\expandafter\def\csname cvhi@g2.drop|perth|WB885\endcsname{30.5}
\expandafter\def\csname cvd@g2.drop|perth|WB885\endcsname{300}
\expandafter\def\csname cv@g2.drop|timbre|AP_g722_WB1265\endcsname{2.7}
\expandafter\def\csname cvlo@g2.drop|timbre|AP_g722_WB1265\endcsname{1.0}
\expandafter\def\csname cvhi@g2.drop|timbre|AP_g722_WB1265\endcsname{4.4}
\expandafter\def\csname cvd@g2.drop|timbre|AP_g722_WB1265\endcsname{300}
\expandafter\def\csname cv@g2.drop|timbre|AP_opus16\endcsname{0.0}
\expandafter\def\csname cvlo@g2.drop|timbre|AP_opus16\endcsname{0.0}
\expandafter\def\csname cvhi@g2.drop|timbre|AP_opus16\endcsname{0.0}
\expandafter\def\csname cvd@g2.drop|timbre|AP_opus16\endcsname{300}
\expandafter\def\csname cv@g2.drop|timbre|AP_ulaw_G729\endcsname{77.3}
\expandafter\def\csname cvlo@g2.drop|timbre|AP_ulaw_G729\endcsname{73.2}
\expandafter\def\csname cvhi@g2.drop|timbre|AP_ulaw_G729\endcsname{81.7}
\expandafter\def\csname cvd@g2.drop|timbre|AP_ulaw_G729\endcsname{300}
\expandafter\def\csname cv@g2.drop|timbre|AP_ulaw_NB122\endcsname{50.7}
\expandafter\def\csname cvlo@g2.drop|timbre|AP_ulaw_NB122\endcsname{45.0}
\expandafter\def\csname cvhi@g2.drop|timbre|AP_ulaw_NB122\endcsname{56.3}
\expandafter\def\csname cvd@g2.drop|timbre|AP_ulaw_NB122\endcsname{300}
\expandafter\def\csname cv@g2.drop|timbre|AP_ulaw_WB1265\endcsname{6.7}
\expandafter\def\csname cvlo@g2.drop|timbre|AP_ulaw_WB1265\endcsname{1.0}
\expandafter\def\csname cvhi@g2.drop|timbre|AP_ulaw_WB1265\endcsname{12.6}
\expandafter\def\csname cvd@g2.drop|timbre|AP_ulaw_WB1265\endcsname{300}
\expandafter\def\csname cv@g2.drop|timbre|CA_jbm10\endcsname{33.3}
\expandafter\def\csname cvlo@g2.drop|timbre|CA_jbm10\endcsname{28.1}
\expandafter\def\csname cvhi@g2.drop|timbre|CA_jbm10\endcsname{38.8}
\expandafter\def\csname cvd@g2.drop|timbre|CA_jbm10\endcsname{300}
\expandafter\def\csname cv@g2.drop|timbre|CA_jbm5\endcsname{33.7}
\expandafter\def\csname cvlo@g2.drop|timbre|CA_jbm5\endcsname{28.3}
\expandafter\def\csname cvhi@g2.drop|timbre|CA_jbm5\endcsname{39.5}
\expandafter\def\csname cvd@g2.drop|timbre|CA_jbm5\endcsname{300}
\expandafter\def\csname cv@g2.drop|timbre|EVS_CA132\endcsname{28.7}
\expandafter\def\csname cvlo@g2.drop|timbre|EVS_CA132\endcsname{24.2}
\expandafter\def\csname cvhi@g2.drop|timbre|EVS_CA132\endcsname{33.5}
\expandafter\def\csname cvd@g2.drop|timbre|EVS_CA132\endcsname{300}
\expandafter\def\csname cv@g2.drop|timbre|EVS_IO1265\endcsname{7.3}
\expandafter\def\csname cvlo@g2.drop|timbre|EVS_IO1265\endcsname{4.7}
\expandafter\def\csname cvhi@g2.drop|timbre|EVS_IO1265\endcsname{10.3}
\expandafter\def\csname cvd@g2.drop|timbre|EVS_IO1265\endcsname{300}
\expandafter\def\csname cv@g2.drop|timbre|EVS_SWB132\endcsname{21.7}
\expandafter\def\csname cvlo@g2.drop|timbre|EVS_SWB132\endcsname{16.8}
\expandafter\def\csname cvhi@g2.drop|timbre|EVS_SWB132\endcsname{26.5}
\expandafter\def\csname cvd@g2.drop|timbre|EVS_SWB132\endcsname{300}
\expandafter\def\csname cv@g2.drop|timbre|EVS_SWB244\endcsname{0.0}
\expandafter\def\csname cvlo@g2.drop|timbre|EVS_SWB244\endcsname{0.0}
\expandafter\def\csname cvhi@g2.drop|timbre|EVS_SWB244\endcsname{0.0}
\expandafter\def\csname cvd@g2.drop|timbre|EVS_SWB244\endcsname{300}
\expandafter\def\csname cv@g2.drop|timbre|G729\endcsname{73.7}
\expandafter\def\csname cvlo@g2.drop|timbre|G729\endcsname{69.6}
\expandafter\def\csname cvhi@g2.drop|timbre|G729\endcsname{77.8}
\expandafter\def\csname cvd@g2.drop|timbre|G729\endcsname{300}
\expandafter\def\csname cv@g2.drop|timbre|G729_gil3\endcsname{76.3}
\expandafter\def\csname cvlo@g2.drop|timbre|G729_gil3\endcsname{72.0}
\expandafter\def\csname cvhi@g2.drop|timbre|G729_gil3\endcsname{80.7}
\expandafter\def\csname cvd@g2.drop|timbre|G729_gil3\endcsname{300}
\expandafter\def\csname cv@g2.drop|timbre|G729_rand3\endcsname{74.7}
\expandafter\def\csname cvlo@g2.drop|timbre|G729_rand3\endcsname{70.7}
\expandafter\def\csname cvhi@g2.drop|timbre|G729_rand3\endcsname{78.7}
\expandafter\def\csname cvd@g2.drop|timbre|G729_rand3\endcsname{300}
\expandafter\def\csname cv@g2.drop|timbre|NB475\endcsname{83.3}
\expandafter\def\csname cvlo@g2.drop|timbre|NB475\endcsname{79.7}
\expandafter\def\csname cvhi@g2.drop|timbre|NB475\endcsname{87.0}
\expandafter\def\csname cvd@g2.drop|timbre|NB475\endcsname{300}
\expandafter\def\csname cv@g2.drop|timbre|NB59\endcsname{81.3}
\expandafter\def\csname cvlo@g2.drop|timbre|NB59\endcsname{77.6}
\expandafter\def\csname cvhi@g2.drop|timbre|NB59\endcsname{85.1}
\expandafter\def\csname cvd@g2.drop|timbre|NB59\endcsname{300}
\expandafter\def\csname cv@g2.drop|timbre|NB74\endcsname{71.7}
\expandafter\def\csname cvlo@g2.drop|timbre|NB74\endcsname{67.2}
\expandafter\def\csname cvhi@g2.drop|timbre|NB74\endcsname{76.2}
\expandafter\def\csname cvd@g2.drop|timbre|NB74\endcsname{300}
\expandafter\def\csname cv@g2.drop|timbre|OP24\endcsname{0.0}
\expandafter\def\csname cvlo@g2.drop|timbre|OP24\endcsname{0.0}
\expandafter\def\csname cvhi@g2.drop|timbre|OP24\endcsname{0.0}
\expandafter\def\csname cvd@g2.drop|timbre|OP24\endcsname{300}
\expandafter\def\csname cv@g2.drop|timbre|OP24_rand3\endcsname{0.0}
\expandafter\def\csname cvlo@g2.drop|timbre|OP24_rand3\endcsname{0.0}
\expandafter\def\csname cvhi@g2.drop|timbre|OP24_rand3\endcsname{0.0}
\expandafter\def\csname cvd@g2.drop|timbre|OP24_rand3\endcsname{300}
\expandafter\def\csname cv@g2.drop|timbre|OP24_rand3_fec\endcsname{0.0}
\expandafter\def\csname cvlo@g2.drop|timbre|OP24_rand3_fec\endcsname{0.0}
\expandafter\def\csname cvhi@g2.drop|timbre|OP24_rand3_fec\endcsname{0.0}
\expandafter\def\csname cvd@g2.drop|timbre|OP24_rand3_fec\endcsname{300}
\expandafter\def\csname cv@g2.drop|timbre|P1_gil3\endcsname{2.7}
\expandafter\def\csname cvlo@g2.drop|timbre|P1_gil3\endcsname{1.0}
\expandafter\def\csname cvhi@g2.drop|timbre|P1_gil3\endcsname{4.6}
\expandafter\def\csname cvd@g2.drop|timbre|P1_gil3\endcsname{300}
\expandafter\def\csname cv@g2.drop|timbre|P1_rand3\endcsname{2.3}
\expandafter\def\csname cvlo@g2.drop|timbre|P1_rand3\endcsname{0.7}
\expandafter\def\csname cvhi@g2.drop|timbre|P1_rand3\endcsname{4.3}
\expandafter\def\csname cvd@g2.drop|timbre|P1_rand3\endcsname{300}
\expandafter\def\csname cv@g2.drop|timbre|P2_jbm10\endcsname{21.7}
\expandafter\def\csname cvlo@g2.drop|timbre|P2_jbm10\endcsname{16.7}
\expandafter\def\csname cvhi@g2.drop|timbre|P2_jbm10\endcsname{27.0}
\expandafter\def\csname cvd@g2.drop|timbre|P2_jbm10\endcsname{300}
\expandafter\def\csname cv@g2.drop|timbre|P2_jbm5\endcsname{24.0}
\expandafter\def\csname cvlo@g2.drop|timbre|P2_jbm5\endcsname{18.8}
\expandafter\def\csname cvhi@g2.drop|timbre|P2_jbm5\endcsname{29.3}
\expandafter\def\csname cvd@g2.drop|timbre|P2_jbm5\endcsname{300}
\expandafter\def\csname cv@g2.drop|timbre|P3_gil3\endcsname{49.7}
\expandafter\def\csname cvlo@g2.drop|timbre|P3_gil3\endcsname{44.4}
\expandafter\def\csname cvhi@g2.drop|timbre|P3_gil3\endcsname{54.8}
\expandafter\def\csname cvd@g2.drop|timbre|P3_gil3\endcsname{300}
\expandafter\def\csname cv@g2.drop|timbre|P3_rand3\endcsname{48.3}
\expandafter\def\csname cvlo@g2.drop|timbre|P3_rand3\endcsname{43.0}
\expandafter\def\csname cvhi@g2.drop|timbre|P3_rand3\endcsname{53.5}
\expandafter\def\csname cvd@g2.drop|timbre|P3_rand3\endcsname{300}
\expandafter\def\csname cv@g2.drop|timbre|WB660\endcsname{54.0}
\expandafter\def\csname cvlo@g2.drop|timbre|WB660\endcsname{47.5}
\expandafter\def\csname cvhi@g2.drop|timbre|WB660\endcsname{60.1}
\expandafter\def\csname cvd@g2.drop|timbre|WB660\endcsname{300}
\expandafter\def\csname cv@g2.drop|timbre|WB885\endcsname{22.7}
\expandafter\def\csname cvlo@g2.drop|timbre|WB885\endcsname{18.1}
\expandafter\def\csname cvhi@g2.drop|timbre|WB885\endcsname{27.2}
\expandafter\def\csname cvd@g2.drop|timbre|WB885\endcsname{300}
\expandafter\def\csname cv@g2.drop|wavmark|AP_g722_WB1265\endcsname{95.0}
\expandafter\def\csname cvlo@g2.drop|wavmark|AP_g722_WB1265\endcsname{92.4}
\expandafter\def\csname cvhi@g2.drop|wavmark|AP_g722_WB1265\endcsname{97.3}
\expandafter\def\csname cvd@g2.drop|wavmark|AP_g722_WB1265\endcsname{300}
\expandafter\def\csname cv@g2.drop|wavmark|AP_opus16\endcsname{11.7}
\expandafter\def\csname cvlo@g2.drop|wavmark|AP_opus16\endcsname{7.8}
\expandafter\def\csname cvhi@g2.drop|wavmark|AP_opus16\endcsname{15.4}
\expandafter\def\csname cvd@g2.drop|wavmark|AP_opus16\endcsname{300}
\expandafter\def\csname cv@g2.drop|wavmark|AP_ulaw_G729\endcsname{98.0}
\expandafter\def\csname cvlo@g2.drop|wavmark|AP_ulaw_G729\endcsname{95.6}
\expandafter\def\csname cvhi@g2.drop|wavmark|AP_ulaw_G729\endcsname{99.7}
\expandafter\def\csname cvd@g2.drop|wavmark|AP_ulaw_G729\endcsname{300}
\expandafter\def\csname cv@g2.drop|wavmark|AP_ulaw_NB122\endcsname{96.3}
\expandafter\def\csname cvlo@g2.drop|wavmark|AP_ulaw_NB122\endcsname{93.3}
\expandafter\def\csname cvhi@g2.drop|wavmark|AP_ulaw_NB122\endcsname{98.7}
\expandafter\def\csname cvd@g2.drop|wavmark|AP_ulaw_NB122\endcsname{300}
\expandafter\def\csname cv@g2.drop|wavmark|AP_ulaw_WB1265\endcsname{93.3}
\expandafter\def\csname cvlo@g2.drop|wavmark|AP_ulaw_WB1265\endcsname{89.9}
\expandafter\def\csname cvhi@g2.drop|wavmark|AP_ulaw_WB1265\endcsname{96.3}
\expandafter\def\csname cvd@g2.drop|wavmark|AP_ulaw_WB1265\endcsname{300}
\expandafter\def\csname cv@g2.drop|wavmark|CA_jbm10\endcsname{100.0}
\expandafter\def\csname cvlo@g2.drop|wavmark|CA_jbm10\endcsname{100.0}
\expandafter\def\csname cvhi@g2.drop|wavmark|CA_jbm10\endcsname{100.0}
\expandafter\def\csname cvd@g2.drop|wavmark|CA_jbm10\endcsname{300}
\expandafter\def\csname cv@g2.drop|wavmark|CA_jbm5\endcsname{100.0}
\expandafter\def\csname cvlo@g2.drop|wavmark|CA_jbm5\endcsname{100.0}
\expandafter\def\csname cvhi@g2.drop|wavmark|CA_jbm5\endcsname{100.0}
\expandafter\def\csname cvd@g2.drop|wavmark|CA_jbm5\endcsname{300}
\expandafter\def\csname cv@g2.drop|wavmark|EVS_CA132\endcsname{100.0}
\expandafter\def\csname cvlo@g2.drop|wavmark|EVS_CA132\endcsname{100.0}
\expandafter\def\csname cvhi@g2.drop|wavmark|EVS_CA132\endcsname{100.0}
\expandafter\def\csname cvd@g2.drop|wavmark|EVS_CA132\endcsname{300}
\expandafter\def\csname cv@g2.drop|wavmark|EVS_IO1265\endcsname{92.0}
\expandafter\def\csname cvlo@g2.drop|wavmark|EVS_IO1265\endcsname{88.2}
\expandafter\def\csname cvhi@g2.drop|wavmark|EVS_IO1265\endcsname{95.3}
\expandafter\def\csname cvd@g2.drop|wavmark|EVS_IO1265\endcsname{300}
\expandafter\def\csname cv@g2.drop|wavmark|EVS_SWB132\endcsname{98.0}
\expandafter\def\csname cvlo@g2.drop|wavmark|EVS_SWB132\endcsname{96.3}
\expandafter\def\csname cvhi@g2.drop|wavmark|EVS_SWB132\endcsname{99.3}
\expandafter\def\csname cvd@g2.drop|wavmark|EVS_SWB132\endcsname{300}
\expandafter\def\csname cv@g2.drop|wavmark|EVS_SWB244\endcsname{6.3}
\expandafter\def\csname cvlo@g2.drop|wavmark|EVS_SWB244\endcsname{3.7}
\expandafter\def\csname cvhi@g2.drop|wavmark|EVS_SWB244\endcsname{9.3}
\expandafter\def\csname cvd@g2.drop|wavmark|EVS_SWB244\endcsname{300}
\expandafter\def\csname cv@g2.drop|wavmark|G729\endcsname{98.0}
\expandafter\def\csname cvlo@g2.drop|wavmark|G729\endcsname{95.6}
\expandafter\def\csname cvhi@g2.drop|wavmark|G729\endcsname{99.7}
\expandafter\def\csname cvd@g2.drop|wavmark|G729\endcsname{300}
\expandafter\def\csname cv@g2.drop|wavmark|G729_gil3\endcsname{98.0}
\expandafter\def\csname cvlo@g2.drop|wavmark|G729_gil3\endcsname{95.6}
\expandafter\def\csname cvhi@g2.drop|wavmark|G729_gil3\endcsname{99.7}
\expandafter\def\csname cvd@g2.drop|wavmark|G729_gil3\endcsname{300}
\expandafter\def\csname cv@g2.drop|wavmark|G729_rand3\endcsname{98.0}
\expandafter\def\csname cvlo@g2.drop|wavmark|G729_rand3\endcsname{95.6}
\expandafter\def\csname cvhi@g2.drop|wavmark|G729_rand3\endcsname{99.7}
\expandafter\def\csname cvd@g2.drop|wavmark|G729_rand3\endcsname{300}
\expandafter\def\csname cv@g2.drop|wavmark|NB475\endcsname{98.0}
\expandafter\def\csname cvlo@g2.drop|wavmark|NB475\endcsname{95.6}
\expandafter\def\csname cvhi@g2.drop|wavmark|NB475\endcsname{99.7}
\expandafter\def\csname cvd@g2.drop|wavmark|NB475\endcsname{300}
\expandafter\def\csname cv@g2.drop|wavmark|NB59\endcsname{98.0}
\expandafter\def\csname cvlo@g2.drop|wavmark|NB59\endcsname{95.6}
\expandafter\def\csname cvhi@g2.drop|wavmark|NB59\endcsname{99.7}
\expandafter\def\csname cvd@g2.drop|wavmark|NB59\endcsname{300}
\expandafter\def\csname cv@g2.drop|wavmark|NB74\endcsname{97.7}
\expandafter\def\csname cvlo@g2.drop|wavmark|NB74\endcsname{95.3}
\expandafter\def\csname cvhi@g2.drop|wavmark|NB74\endcsname{99.7}
\expandafter\def\csname cvd@g2.drop|wavmark|NB74\endcsname{300}
\expandafter\def\csname cv@g2.drop|wavmark|OP24\endcsname{0.3}
\expandafter\def\csname cvlo@g2.drop|wavmark|OP24\endcsname{0.0}
\expandafter\def\csname cvhi@g2.drop|wavmark|OP24\endcsname{1.0}
\expandafter\def\csname cvd@g2.drop|wavmark|OP24\endcsname{300}
\expandafter\def\csname cv@g2.drop|wavmark|OP24_rand3\endcsname{1.3}
\expandafter\def\csname cvlo@g2.drop|wavmark|OP24_rand3\endcsname{0.3}
\expandafter\def\csname cvhi@g2.drop|wavmark|OP24_rand3\endcsname{2.7}
\expandafter\def\csname cvd@g2.drop|wavmark|OP24_rand3\endcsname{300}
\expandafter\def\csname cv@g2.drop|wavmark|OP24_rand3_fec\endcsname{6.7}
\expandafter\def\csname cvlo@g2.drop|wavmark|OP24_rand3_fec\endcsname{4.0}
\expandafter\def\csname cvhi@g2.drop|wavmark|OP24_rand3_fec\endcsname{9.9}
\expandafter\def\csname cvd@g2.drop|wavmark|OP24_rand3_fec\endcsname{300}
\expandafter\def\csname cv@g2.drop|wavmark|P1_gil3\endcsname{93.7}
\expandafter\def\csname cvlo@g2.drop|wavmark|P1_gil3\endcsname{90.7}
\expandafter\def\csname cvhi@g2.drop|wavmark|P1_gil3\endcsname{96.3}
\expandafter\def\csname cvd@g2.drop|wavmark|P1_gil3\endcsname{300}
\expandafter\def\csname cv@g2.drop|wavmark|P1_rand3\endcsname{94.3}
\expandafter\def\csname cvlo@g2.drop|wavmark|P1_rand3\endcsname{91.4}
\expandafter\def\csname cvhi@g2.drop|wavmark|P1_rand3\endcsname{96.7}
\expandafter\def\csname cvd@g2.drop|wavmark|P1_rand3\endcsname{300}
\expandafter\def\csname cv@g2.drop|wavmark|P2_jbm10\endcsname{99.0}
\expandafter\def\csname cvlo@g2.drop|wavmark|P2_jbm10\endcsname{97.7}
\expandafter\def\csname cvhi@g2.drop|wavmark|P2_jbm10\endcsname{100.0}
\expandafter\def\csname cvd@g2.drop|wavmark|P2_jbm10\endcsname{300}
\expandafter\def\csname cv@g2.drop|wavmark|P2_jbm5\endcsname{98.7}
\expandafter\def\csname cvlo@g2.drop|wavmark|P2_jbm5\endcsname{97.3}
\expandafter\def\csname cvhi@g2.drop|wavmark|P2_jbm5\endcsname{99.7}
\expandafter\def\csname cvd@g2.drop|wavmark|P2_jbm5\endcsname{300}
\expandafter\def\csname cv@g2.drop|wavmark|P3_gil3\endcsname{97.0}
\expandafter\def\csname cvlo@g2.drop|wavmark|P3_gil3\endcsname{94.3}
\expandafter\def\csname cvhi@g2.drop|wavmark|P3_gil3\endcsname{99.0}
\expandafter\def\csname cvd@g2.drop|wavmark|P3_gil3\endcsname{300}
\expandafter\def\csname cv@g2.drop|wavmark|P3_rand3\endcsname{96.7}
\expandafter\def\csname cvlo@g2.drop|wavmark|P3_rand3\endcsname{93.7}
\expandafter\def\csname cvhi@g2.drop|wavmark|P3_rand3\endcsname{99.0}
\expandafter\def\csname cvd@g2.drop|wavmark|P3_rand3\endcsname{300}
\expandafter\def\csname cv@g2.drop|wavmark|WB660\endcsname{100.0}
\expandafter\def\csname cvlo@g2.drop|wavmark|WB660\endcsname{100.0}
\expandafter\def\csname cvhi@g2.drop|wavmark|WB660\endcsname{100.0}
\expandafter\def\csname cvd@g2.drop|wavmark|WB660\endcsname{300}
\expandafter\def\csname cv@g2.drop|wavmark|WB885\endcsname{100.0}
\expandafter\def\csname cvlo@g2.drop|wavmark|WB885\endcsname{100.0}
\expandafter\def\csname cvhi@g2.drop|wavmark|WB885\endcsname{100.0}
\expandafter\def\csname cvd@g2.drop|wavmark|WB885\endcsname{300}
\expandafter\def\csname cv@g2.mech.delta.audioseal_base.P1.gain_db_broadband_median\endcsname{11}
\expandafter\def\csname cvd@g2.mech.delta.audioseal_base.P1.gain_db_broadband_median\endcsname{200}
\expandafter\def\csname cv@g2.mech.delta.audioseal_base.P1.rho_broadband_median\endcsname{0.142}
\expandafter\def\csname cvd@g2.mech.delta.audioseal_base.P1.rho_broadband_median\endcsname{200}
\expandafter\def\csname cv@g2.mech.delta.audioseal_base.P2.gain_db_broadband_median\endcsname{11.5}
\expandafter\def\csname cvd@g2.mech.delta.audioseal_base.P2.gain_db_broadband_median\endcsname{200}
\expandafter\def\csname cv@g2.mech.delta.audioseal_base.P2.rho_broadband_median\endcsname{0.13}
\expandafter\def\csname cvd@g2.mech.delta.audioseal_base.P2.rho_broadband_median\endcsname{200}
\expandafter\def\csname cv@g2.mech.delta.audioseal_base.P3.gain_db_broadband_median\endcsname{8.57}
\expandafter\def\csname cvd@g2.mech.delta.audioseal_base.P3.gain_db_broadband_median\endcsname{200}
\expandafter\def\csname cv@g2.mech.delta.audioseal_base.P3.rho_broadband_median\endcsname{0.235}
\expandafter\def\csname cvd@g2.mech.delta.audioseal_base.P3.rho_broadband_median\endcsname{200}
\expandafter\def\csname cv@g2.mech.delta.audioseal_streaming.P1.gain_db_broadband_median\endcsname{10.8}
\expandafter\def\csname cvd@g2.mech.delta.audioseal_streaming.P1.gain_db_broadband_median\endcsname{200}
\expandafter\def\csname cv@g2.mech.delta.audioseal_streaming.P1.rho_broadband_median\endcsname{0.111}
\expandafter\def\csname cvd@g2.mech.delta.audioseal_streaming.P1.rho_broadband_median\endcsname{200}
\expandafter\def\csname cv@g2.mech.delta.audioseal_streaming.P2.gain_db_broadband_median\endcsname{11}
\expandafter\def\csname cvd@g2.mech.delta.audioseal_streaming.P2.gain_db_broadband_median\endcsname{200}
\expandafter\def\csname cv@g2.mech.delta.audioseal_streaming.P2.rho_broadband_median\endcsname{0.121}
\expandafter\def\csname cvd@g2.mech.delta.audioseal_streaming.P2.rho_broadband_median\endcsname{200}
\expandafter\def\csname cv@g2.mech.delta.audioseal_streaming.P3.gain_db_broadband_median\endcsname{7.38}
\expandafter\def\csname cvd@g2.mech.delta.audioseal_streaming.P3.gain_db_broadband_median\endcsname{200}
\expandafter\def\csname cv@g2.mech.delta.audioseal_streaming.P3.rho_broadband_median\endcsname{0.0007}
\expandafter\def\csname cvd@g2.mech.delta.audioseal_streaming.P3.rho_broadband_median\endcsname{200}
\expandafter\def\csname cv@g2.mech.delta.aware.P1.gain_db_broadband_median\endcsname{3.5}
\expandafter\def\csname cvd@g2.mech.delta.aware.P1.gain_db_broadband_median\endcsname{200}
\expandafter\def\csname cv@g2.mech.delta.aware.P1.rho_broadband_median\endcsname{0.556}
\expandafter\def\csname cvd@g2.mech.delta.aware.P1.rho_broadband_median\endcsname{200}
\expandafter\def\csname cv@g2.mech.delta.aware.P2.gain_db_broadband_median\endcsname{3.67}
\expandafter\def\csname cvd@g2.mech.delta.aware.P2.gain_db_broadband_median\endcsname{200}
\expandafter\def\csname cv@g2.mech.delta.aware.P2.rho_broadband_median\endcsname{0.546}
\expandafter\def\csname cvd@g2.mech.delta.aware.P2.rho_broadband_median\endcsname{200}
\expandafter\def\csname cv@g2.mech.delta.aware.P3.gain_db_broadband_median\endcsname{1.91}
\expandafter\def\csname cvd@g2.mech.delta.aware.P3.gain_db_broadband_median\endcsname{200}
\expandafter\def\csname cv@g2.mech.delta.aware.P3.rho_broadband_median\endcsname{0.628}
\expandafter\def\csname cvd@g2.mech.delta.aware.P3.rho_broadband_median\endcsname{200}
\expandafter\def\csname cv@g2.mech.delta.craw.P1.gain_db_broadband_median\endcsname{3.32}
\expandafter\def\csname cvd@g2.mech.delta.craw.P1.gain_db_broadband_median\endcsname{200}
\expandafter\def\csname cv@g2.mech.delta.craw.P1.rho_broadband_median\endcsname{0.484}
\expandafter\def\csname cvd@g2.mech.delta.craw.P1.rho_broadband_median\endcsname{200}
\expandafter\def\csname cv@g2.mech.delta.craw.P2.gain_db_broadband_median\endcsname{3.38}
\expandafter\def\csname cvd@g2.mech.delta.craw.P2.gain_db_broadband_median\endcsname{200}
\expandafter\def\csname cv@g2.mech.delta.craw.P2.rho_broadband_median\endcsname{0.458}
\expandafter\def\csname cvd@g2.mech.delta.craw.P2.rho_broadband_median\endcsname{200}
\expandafter\def\csname cv@g2.mech.delta.craw.P3.gain_db_broadband_median\endcsname{1.52}
\expandafter\def\csname cvd@g2.mech.delta.craw.P3.gain_db_broadband_median\endcsname{200}
\expandafter\def\csname cv@g2.mech.delta.craw.P3.rho_broadband_median\endcsname{0.508}
\expandafter\def\csname cvd@g2.mech.delta.craw.P3.rho_broadband_median\endcsname{200}
\expandafter\def\csname cv@g2.mech.delta.perth.P1.gain_db_broadband_median\endcsname{2.81}
\expandafter\def\csname cvd@g2.mech.delta.perth.P1.gain_db_broadband_median\endcsname{200}
\expandafter\def\csname cv@g2.mech.delta.perth.P1.rho_broadband_median\endcsname{0.607}
\expandafter\def\csname cvd@g2.mech.delta.perth.P1.rho_broadband_median\endcsname{200}
\expandafter\def\csname cv@g2.mech.delta.perth.P2.gain_db_broadband_median\endcsname{2.92}
\expandafter\def\csname cvd@g2.mech.delta.perth.P2.gain_db_broadband_median\endcsname{200}
\expandafter\def\csname cv@g2.mech.delta.perth.P2.rho_broadband_median\endcsname{0.604}
\expandafter\def\csname cvd@g2.mech.delta.perth.P2.rho_broadband_median\endcsname{200}
\expandafter\def\csname cv@g2.mech.delta.perth.P3.gain_db_broadband_median\endcsname{1.63}
\expandafter\def\csname cvd@g2.mech.delta.perth.P3.gain_db_broadband_median\endcsname{200}
\expandafter\def\csname cv@g2.mech.delta.perth.P3.rho_broadband_median\endcsname{0.579}
\expandafter\def\csname cvd@g2.mech.delta.perth.P3.rho_broadband_median\endcsname{200}
\expandafter\def\csname cv@g2.mech.delta.timbre.P1.gain_db_broadband_median\endcsname{11.5}
\expandafter\def\csname cvd@g2.mech.delta.timbre.P1.gain_db_broadband_median\endcsname{200}
\expandafter\def\csname cv@g2.mech.delta.timbre.P1.rho_broadband_median\endcsname{0.12}
\expandafter\def\csname cvd@g2.mech.delta.timbre.P1.rho_broadband_median\endcsname{200}
\expandafter\def\csname cv@g2.mech.delta.timbre.P2.gain_db_broadband_median\endcsname{11.7}
\expandafter\def\csname cvd@g2.mech.delta.timbre.P2.gain_db_broadband_median\endcsname{200}
\expandafter\def\csname cv@g2.mech.delta.timbre.P2.rho_broadband_median\endcsname{0.109}
\expandafter\def\csname cvd@g2.mech.delta.timbre.P2.rho_broadband_median\endcsname{200}
\expandafter\def\csname cv@g2.mech.delta.timbre.P3.gain_db_broadband_median\endcsname{8.6}
\expandafter\def\csname cvd@g2.mech.delta.timbre.P3.gain_db_broadband_median\endcsname{200}
\expandafter\def\csname cv@g2.mech.delta.timbre.P3.rho_broadband_median\endcsname{0.136}
\expandafter\def\csname cvd@g2.mech.delta.timbre.P3.rho_broadband_median\endcsname{200}
\expandafter\def\csname cv@g2.mech.delta.wavmark.P1.gain_db_broadband_median\endcsname{20.4}
\expandafter\def\csname cvd@g2.mech.delta.wavmark.P1.gain_db_broadband_median\endcsname{200}
\expandafter\def\csname cv@g2.mech.delta.wavmark.P1.rho_broadband_median\endcsname{0.0367}
\expandafter\def\csname cvd@g2.mech.delta.wavmark.P1.rho_broadband_median\endcsname{200}
\expandafter\def\csname cv@g2.mech.delta.wavmark.P2.gain_db_broadband_median\endcsname{20.9}
\expandafter\def\csname cvd@g2.mech.delta.wavmark.P2.gain_db_broadband_median\endcsname{200}
\expandafter\def\csname cv@g2.mech.delta.wavmark.P2.rho_broadband_median\endcsname{0.0311}
\expandafter\def\csname cvd@g2.mech.delta.wavmark.P2.rho_broadband_median\endcsname{200}
\expandafter\def\csname cv@g2.mech.delta.wavmark.P3.gain_db_broadband_median\endcsname{17.6}
\expandafter\def\csname cvd@g2.mech.delta.wavmark.P3.gain_db_broadband_median\endcsname{200}
\expandafter\def\csname cv@g2.mech.delta.wavmark.P3.rho_broadband_median\endcsname{0.0346}
\expandafter\def\csname cvd@g2.mech.delta.wavmark.P3.rho_broadband_median\endcsname{200}
\expandafter\def\csname cv@g2.o16.g1_output_reproduced\endcsname{50}
\expandafter\def\csname cvn@g2.o16.g1_output_reproduced\endcsname{50}
\expandafter\def\csname cvd@g2.o16.g1_output_reproduced\endcsname{50}
\expandafter\def\csname cv@g2.o16.levelled.clean.tpr\endcsname{1}
\expandafter\def\csname cvn@g2.o16.levelled.clean.tpr\endcsname{50}
\expandafter\def\csname cvd@g2.o16.levelled.clean.tpr\endcsname{50}
\expandafter\def\csname cv@g2.o16.levelled.ff_audio.tpr\endcsname{1}
\expandafter\def\csname cvn@g2.o16.levelled.ff_audio.tpr\endcsname{50}
\expandafter\def\csname cvd@g2.o16.levelled.ff_audio.tpr\endcsname{50}
\expandafter\def\csname cv@g2.o16.levelled.ff_c9.tpr\endcsname{1}
\expandafter\def\csname cvn@g2.o16.levelled.ff_c9.tpr\endcsname{50}
\expandafter\def\csname cvd@g2.o16.levelled.ff_c9.tpr\endcsname{50}
\expandafter\def\csname cv@g2.o16.levelled.ff_cutoff8000.tpr\endcsname{1}
\expandafter\def\csname cvn@g2.o16.levelled.ff_cutoff8000.tpr\endcsname{50}
\expandafter\def\csname cvd@g2.o16.levelled.ff_cutoff8000.tpr\endcsname{50}
\expandafter\def\csname cv@g2.o16.levelled.ff_fd20.tpr\endcsname{1}
\expandafter\def\csname cvn@g2.o16.levelled.ff_fd20.tpr\endcsname{50}
\expandafter\def\csname cvd@g2.o16.levelled.ff_fd20.tpr\endcsname{50}
\expandafter\def\csname cv@g2.o16.levelled.ff_in48k.tpr\endcsname{1}
\expandafter\def\csname cvn@g2.o16.levelled.ff_in48k.tpr\endcsname{50}
\expandafter\def\csname cvd@g2.o16.levelled.ff_in48k.tpr\endcsname{50}
\expandafter\def\csname cv@g2.o16.levelled.ff_pilot.tpr\endcsname{1}
\expandafter\def\csname cvn@g2.o16.levelled.ff_pilot.tpr\endcsname{50}
\expandafter\def\csname cvd@g2.o16.levelled.ff_pilot.tpr\endcsname{50}
\expandafter\def\csname cv@g2.o16.levelled.od_audio_WB_c10.tpr\endcsname{0.24}
\expandafter\def\csname cvn@g2.o16.levelled.od_audio_WB_c10.tpr\endcsname{12}
\expandafter\def\csname cvd@g2.o16.levelled.od_audio_WB_c10.tpr\endcsname{50}
\expandafter\def\csname cv@g2.o16.levelled.od_audio_auto_c10.tpr\endcsname{0.24}
\expandafter\def\csname cvn@g2.o16.levelled.od_audio_auto_c10.tpr\endcsname{12}
\expandafter\def\csname cvd@g2.o16.levelled.od_audio_auto_c10.tpr\endcsname{50}
\expandafter\def\csname cv@g2.o16.levelled.od_voip_FB_c10.tpr\endcsname{0.28}
\expandafter\def\csname cvn@g2.o16.levelled.od_voip_FB_c10.tpr\endcsname{14}
\expandafter\def\csname cvd@g2.o16.levelled.od_voip_FB_c10.tpr\endcsname{50}
\expandafter\def\csname cv@g2.o16.levelled.od_voip_WB_c10.tpr\endcsname{0.28}
\expandafter\def\csname cvn@g2.o16.levelled.od_voip_WB_c10.tpr\endcsname{14}
\expandafter\def\csname cvd@g2.o16.levelled.od_voip_WB_c10.tpr\endcsname{50}
\expandafter\def\csname cv@g2.o16.levelled.od_voip_WB_c10_cbr.tpr\endcsname{0.28}
\expandafter\def\csname cvn@g2.o16.levelled.od_voip_WB_c10_cbr.tpr\endcsname{14}
\expandafter\def\csname cvd@g2.o16.levelled.od_voip_WB_c10_cbr.tpr\endcsname{50}
\expandafter\def\csname cv@g2.o16.levelled.od_voip_WB_c10_dtx.tpr\endcsname{0.26}
\expandafter\def\csname cvn@g2.o16.levelled.od_voip_WB_c10_dtx.tpr\endcsname{13}
\expandafter\def\csname cvd@g2.o16.levelled.od_voip_WB_c10_dtx.tpr\endcsname{50}
\expandafter\def\csname cv@g2.o16.levelled.od_voip_WB_c5.tpr\endcsname{0.18}
\expandafter\def\csname cvn@g2.o16.levelled.od_voip_WB_c5.tpr\endcsname{9}
\expandafter\def\csname cvd@g2.o16.levelled.od_voip_WB_c5.tpr\endcsname{50}
\expandafter\def\csname cv@g2.o16.levelled.od_voip_WB_c9.tpr\endcsname{0.28}
\expandafter\def\csname cvn@g2.o16.levelled.od_voip_WB_c9.tpr\endcsname{14}
\expandafter\def\csname cvd@g2.o16.levelled.od_voip_WB_c9.tpr\endcsname{50}
\expandafter\def\csname cv@g2.o16.levelled.od_voip_auto_c10.tpr\endcsname{0.28}
\expandafter\def\csname cvn@g2.o16.levelled.od_voip_auto_c10.tpr\endcsname{14}
\expandafter\def\csname cvd@g2.o16.levelled.od_voip_auto_c10.tpr\endcsname{50}
\expandafter\def\csname cv@g2.o16.levelled.od_voip_auto_c9.tpr\endcsname{0.28}
\expandafter\def\csname cvn@g2.o16.levelled.od_voip_auto_c9.tpr\endcsname{14}
\expandafter\def\csname cvd@g2.o16.levelled.od_voip_auto_c9.tpr\endcsname{50}
\expandafter\def\csname cv@g2.o16.levelled.x_ffdec48_soxr16.tpr\endcsname{1}
\expandafter\def\csname cvn@g2.o16.levelled.x_ffdec48_soxr16.tpr\endcsname{50}
\expandafter\def\csname cvd@g2.o16.levelled.x_ffdec48_soxr16.tpr\endcsname{50}
\expandafter\def\csname cv@g2.o16.levelled.x_ffenc_oddec.tpr\endcsname{0.34}
\expandafter\def\csname cvn@g2.o16.levelled.x_ffenc_oddec.tpr\endcsname{17}
\expandafter\def\csname cvd@g2.o16.levelled.x_ffenc_oddec.tpr\endcsname{50}
\expandafter\def\csname cv@g2.o16.levelled.x_odenc_ffdec.tpr\endcsname{1}
\expandafter\def\csname cvn@g2.o16.levelled.x_odenc_ffdec.tpr\endcsname{50}
\expandafter\def\csname cvd@g2.o16.levelled.x_odenc_ffdec.tpr\endcsname{50}
\expandafter\def\csname cv@g2.o16.phase.C0.tpr_lag_compensated\endcsname{1}
\expandafter\def\csname cvn@g2.o16.phase.C0.tpr_lag_compensated\endcsname{50}
\expandafter\def\csname cvd@g2.o16.phase.C0.tpr_lag_compensated\endcsname{50}
\expandafter\def\csname cv@g2.o16.phase.C0.tpr_mean_over_40_trims\endcsname{0.832}
\expandafter\def\csname cvd@g2.o16.phase.C0.tpr_mean_over_40_trims\endcsname{50}
\expandafter\def\csname cv@g2.o16.phase.C0.tpr_trim0\endcsname{1}
\expandafter\def\csname cvn@g2.o16.phase.C0.tpr_trim0\endcsname{50}
\expandafter\def\csname cvd@g2.o16.phase.C0.tpr_trim0\endcsname{50}
\expandafter\def\csname cv@g2.o16.phase.O16.tpr_lag_compensated\endcsname{1}
\expandafter\def\csname cvn@g2.o16.phase.O16.tpr_lag_compensated\endcsname{50}
\expandafter\def\csname cvd@g2.o16.phase.O16.tpr_lag_compensated\endcsname{50}
\expandafter\def\csname cv@g2.o16.phase.O16.tpr_mean_over_40_trims\endcsname{0.415}
\expandafter\def\csname cvd@g2.o16.phase.O16.tpr_mean_over_40_trims\endcsname{50}
\expandafter\def\csname cv@g2.o16.phase.O16.tpr_trim0\endcsname{0.28}
\expandafter\def\csname cvn@g2.o16.phase.O16.tpr_trim0\endcsname{14}
\expandafter\def\csname cvd@g2.o16.phase.O16.tpr_trim0\endcsname{50}
\expandafter\def\csname cv@g2.o16.phase.P1+A.tpr_lag_compensated\endcsname{0.2}
\expandafter\def\csname cvn@g2.o16.phase.P1+A.tpr_lag_compensated\endcsname{10}
\expandafter\def\csname cvd@g2.o16.phase.P1+A.tpr_lag_compensated\endcsname{50}
\expandafter\def\csname cv@g2.o16.phase.P1+A.tpr_mean_over_40_trims\endcsname{0.0105}
\expandafter\def\csname cvd@g2.o16.phase.P1+A.tpr_mean_over_40_trims\endcsname{50}
\expandafter\def\csname cv@g2.o16.phase.P1+A.tpr_trim0\endcsname{0}
\expandafter\def\csname cvn@g2.o16.phase.P1+A.tpr_trim0\endcsname{0}
\expandafter\def\csname cvd@g2.o16.phase.P1+A.tpr_trim0\endcsname{50}
\expandafter\def\csname cv@g2.o16.phase.P1.tpr_lag_compensated\endcsname{0.84}
\expandafter\def\csname cvn@g2.o16.phase.P1.tpr_lag_compensated\endcsname{42}
\expandafter\def\csname cvd@g2.o16.phase.P1.tpr_lag_compensated\endcsname{50}
\expandafter\def\csname cv@g2.o16.phase.P1.tpr_mean_over_40_trims\endcsname{0.123}
\expandafter\def\csname cvd@g2.o16.phase.P1.tpr_mean_over_40_trims\endcsname{50}
\expandafter\def\csname cv@g2.o16.phase.P1.tpr_trim0\endcsname{0.04}
\expandafter\def\csname cvn@g2.o16.phase.P1.tpr_trim0\endcsname{2}
\expandafter\def\csname cvd@g2.o16.phase.P1.tpr_trim0\endcsname{50}
\expandafter\def\csname cv@g2.o16.phase.P2.tpr_lag_compensated\endcsname{0.489}
\expandafter\def\csname cvn@g2.o16.phase.P2.tpr_lag_compensated\endcsname{22}
\expandafter\def\csname cvd@g2.o16.phase.P2.tpr_lag_compensated\endcsname{45}
\expandafter\def\csname cv@g2.o16.phase.P2.tpr_mean_over_40_trims\endcsname{0.049}
\expandafter\def\csname cvd@g2.o16.phase.P2.tpr_mean_over_40_trims\endcsname{50}
\expandafter\def\csname cv@g2.o16.phase.P2.tpr_trim0\endcsname{0.48}
\expandafter\def\csname cvn@g2.o16.phase.P2.tpr_trim0\endcsname{24}
\expandafter\def\csname cvd@g2.o16.phase.P2.tpr_trim0\endcsname{50}
\expandafter\def\csname cv@g2.o16.phase.P3+A.tpr_lag_compensated\endcsname{0.08}
\expandafter\def\csname cvn@g2.o16.phase.P3+A.tpr_lag_compensated\endcsname{4}
\expandafter\def\csname cvd@g2.o16.phase.P3+A.tpr_lag_compensated\endcsname{50}
\expandafter\def\csname cv@g2.o16.phase.P3+A.tpr_mean_over_40_trims\endcsname{0.0055}
\expandafter\def\csname cvd@g2.o16.phase.P3+A.tpr_mean_over_40_trims\endcsname{50}
\expandafter\def\csname cv@g2.o16.phase.P3+A.tpr_trim0\endcsname{0}
\expandafter\def\csname cvn@g2.o16.phase.P3+A.tpr_trim0\endcsname{0}
\expandafter\def\csname cvd@g2.o16.phase.P3+A.tpr_trim0\endcsname{50}
\expandafter\def\csname cv@g2.o16.phase.P3.tpr_lag_compensated\endcsname{0.64}
\expandafter\def\csname cvn@g2.o16.phase.P3.tpr_lag_compensated\endcsname{32}
\expandafter\def\csname cvd@g2.o16.phase.P3.tpr_lag_compensated\endcsname{50}
\expandafter\def\csname cv@g2.o16.phase.P3.tpr_mean_over_40_trims\endcsname{0.0685}
\expandafter\def\csname cvd@g2.o16.phase.P3.tpr_mean_over_40_trims\endcsname{50}
\expandafter\def\csname cv@g2.o16.phase.P3.tpr_trim0\endcsname{0.02}
\expandafter\def\csname cvn@g2.o16.phase.P3.tpr_trim0\endcsname{1}
\expandafter\def\csname cvd@g2.o16.phase.P3.tpr_trim0\endcsname{50}
\expandafter\def\csname cv@g2.o16.phase.P4a.tpr_lag_compensated\endcsname{0.04}
\expandafter\def\csname cvn@g2.o16.phase.P4a.tpr_lag_compensated\endcsname{2}
\expandafter\def\csname cvd@g2.o16.phase.P4a.tpr_lag_compensated\endcsname{50}
\expandafter\def\csname cv@g2.o16.phase.P4a.tpr_mean_over_40_trims\endcsname{0.001}
\expandafter\def\csname cvd@g2.o16.phase.P4a.tpr_mean_over_40_trims\endcsname{50}
\expandafter\def\csname cv@g2.o16.phase.P4a.tpr_trim0\endcsname{0}
\expandafter\def\csname cvn@g2.o16.phase.P4a.tpr_trim0\endcsname{0}
\expandafter\def\csname cvd@g2.o16.phase.P4a.tpr_trim0\endcsname{50}
\expandafter\def\csname cv@g2.o16.phase.P5.tpr_lag_compensated\endcsname{0.98}
\expandafter\def\csname cvn@g2.o16.phase.P5.tpr_lag_compensated\endcsname{49}
\expandafter\def\csname cvd@g2.o16.phase.P5.tpr_lag_compensated\endcsname{50}
\expandafter\def\csname cv@g2.o16.phase.P5.tpr_mean_over_40_trims\endcsname{0.141}
\expandafter\def\csname cvd@g2.o16.phase.P5.tpr_mean_over_40_trims\endcsname{50}
\expandafter\def\csname cv@g2.o16.phase.P5.tpr_trim0\endcsname{0.12}
\expandafter\def\csname cvn@g2.o16.phase.P5.tpr_trim0\endcsname{6}
\expandafter\def\csname cvd@g2.o16.phase.P5.tpr_trim0\endcsname{50}
\expandafter\def\csname cv@g2.o16.phase.R-NT.tpr_lag_compensated\endcsname{0.98}
\expandafter\def\csname cvn@g2.o16.phase.R-NT.tpr_lag_compensated\endcsname{49}
\expandafter\def\csname cvd@g2.o16.phase.R-NT.tpr_lag_compensated\endcsname{50}
\expandafter\def\csname cv@g2.o16.phase.R-NT.tpr_mean_over_40_trims\endcsname{0.253}
\expandafter\def\csname cvd@g2.o16.phase.R-NT.tpr_mean_over_40_trims\endcsname{50}
\expandafter\def\csname cv@g2.o16.phase.R-NT.tpr_trim0\endcsname{0.5}
\expandafter\def\csname cvn@g2.o16.phase.R-NT.tpr_trim0\endcsname{25}
\expandafter\def\csname cvd@g2.o16.phase.R-NT.tpr_trim0\endcsname{50}
\expandafter\def\csname cv@g2.o16.phase.clean.tpr_lag_compensated\endcsname{1}
\expandafter\def\csname cvn@g2.o16.phase.clean.tpr_lag_compensated\endcsname{50}
\expandafter\def\csname cvd@g2.o16.phase.clean.tpr_lag_compensated\endcsname{50}
\expandafter\def\csname cv@g2.o16.phase.clean.tpr_mean_over_40_trims\endcsname{0.832}
\expandafter\def\csname cvd@g2.o16.phase.clean.tpr_mean_over_40_trims\endcsname{50}
\expandafter\def\csname cv@g2.o16.phase.clean.tpr_trim0\endcsname{1}
\expandafter\def\csname cvn@g2.o16.phase.clean.tpr_trim0\endcsname{50}
\expandafter\def\csname cvd@g2.o16.phase.clean.tpr_trim0\endcsname{50}
\expandafter\def\csname cv@g2.o16.raw.clean.tpr\endcsname{1}
\expandafter\def\csname cvn@g2.o16.raw.clean.tpr\endcsname{50}
\expandafter\def\csname cvd@g2.o16.raw.clean.tpr\endcsname{50}
\expandafter\def\csname cv@g2.o16.raw.ff_audio.tpr\endcsname{1}
\expandafter\def\csname cvn@g2.o16.raw.ff_audio.tpr\endcsname{50}
\expandafter\def\csname cvd@g2.o16.raw.ff_audio.tpr\endcsname{50}
\expandafter\def\csname cv@g2.o16.raw.ff_c9.tpr\endcsname{1}
\expandafter\def\csname cvn@g2.o16.raw.ff_c9.tpr\endcsname{50}
\expandafter\def\csname cvd@g2.o16.raw.ff_c9.tpr\endcsname{50}
\expandafter\def\csname cv@g2.o16.raw.ff_cutoff8000.tpr\endcsname{1}
\expandafter\def\csname cvn@g2.o16.raw.ff_cutoff8000.tpr\endcsname{50}
\expandafter\def\csname cvd@g2.o16.raw.ff_cutoff8000.tpr\endcsname{50}
\expandafter\def\csname cv@g2.o16.raw.ff_fd20.tpr\endcsname{1}
\expandafter\def\csname cvn@g2.o16.raw.ff_fd20.tpr\endcsname{50}
\expandafter\def\csname cvd@g2.o16.raw.ff_fd20.tpr\endcsname{50}
\expandafter\def\csname cv@g2.o16.raw.ff_in48k.tpr\endcsname{0.98}
\expandafter\def\csname cvn@g2.o16.raw.ff_in48k.tpr\endcsname{49}
\expandafter\def\csname cvd@g2.o16.raw.ff_in48k.tpr\endcsname{50}
\expandafter\def\csname cv@g2.o16.raw.ff_pilot.tpr\endcsname{1}
\expandafter\def\csname cvn@g2.o16.raw.ff_pilot.tpr\endcsname{50}
\expandafter\def\csname cvd@g2.o16.raw.ff_pilot.tpr\endcsname{50}
\expandafter\def\csname cv@g2.o16.raw.od_audio_WB_c10.tpr\endcsname{0.18}
\expandafter\def\csname cvn@g2.o16.raw.od_audio_WB_c10.tpr\endcsname{9}
\expandafter\def\csname cvd@g2.o16.raw.od_audio_WB_c10.tpr\endcsname{50}
\expandafter\def\csname cv@g2.o16.raw.od_audio_auto_c10.tpr\endcsname{0.18}
\expandafter\def\csname cvn@g2.o16.raw.od_audio_auto_c10.tpr\endcsname{9}
\expandafter\def\csname cvd@g2.o16.raw.od_audio_auto_c10.tpr\endcsname{50}
\expandafter\def\csname cv@g2.o16.raw.od_voip_FB_c10.tpr\endcsname{0.36}
\expandafter\def\csname cvn@g2.o16.raw.od_voip_FB_c10.tpr\endcsname{18}
\expandafter\def\csname cvd@g2.o16.raw.od_voip_FB_c10.tpr\endcsname{50}
\expandafter\def\csname cv@g2.o16.raw.od_voip_WB_c10.tpr\endcsname{0.36}
\expandafter\def\csname cvn@g2.o16.raw.od_voip_WB_c10.tpr\endcsname{18}
\expandafter\def\csname cvd@g2.o16.raw.od_voip_WB_c10.tpr\endcsname{50}
\expandafter\def\csname cv@g2.o16.raw.od_voip_WB_c10_cbr.tpr\endcsname{0.28}
\expandafter\def\csname cvn@g2.o16.raw.od_voip_WB_c10_cbr.tpr\endcsname{14}
\expandafter\def\csname cvd@g2.o16.raw.od_voip_WB_c10_cbr.tpr\endcsname{50}
\expandafter\def\csname cv@g2.o16.raw.od_voip_WB_c10_dtx.tpr\endcsname{0.32}
\expandafter\def\csname cvn@g2.o16.raw.od_voip_WB_c10_dtx.tpr\endcsname{16}
\expandafter\def\csname cvd@g2.o16.raw.od_voip_WB_c10_dtx.tpr\endcsname{50}
\expandafter\def\csname cv@g2.o16.raw.od_voip_WB_c5.tpr\endcsname{0.18}
\expandafter\def\csname cvn@g2.o16.raw.od_voip_WB_c5.tpr\endcsname{9}
\expandafter\def\csname cvd@g2.o16.raw.od_voip_WB_c5.tpr\endcsname{50}
\expandafter\def\csname cv@g2.o16.raw.od_voip_WB_c9.tpr\endcsname{0.36}
\expandafter\def\csname cvn@g2.o16.raw.od_voip_WB_c9.tpr\endcsname{18}
\expandafter\def\csname cvd@g2.o16.raw.od_voip_WB_c9.tpr\endcsname{50}
\expandafter\def\csname cv@g2.o16.raw.od_voip_auto_c10.tpr\endcsname{0.36}
\expandafter\def\csname cvn@g2.o16.raw.od_voip_auto_c10.tpr\endcsname{18}
\expandafter\def\csname cvd@g2.o16.raw.od_voip_auto_c10.tpr\endcsname{50}
\expandafter\def\csname cv@g2.o16.raw.od_voip_auto_c9.tpr\endcsname{0.36}
\expandafter\def\csname cvn@g2.o16.raw.od_voip_auto_c9.tpr\endcsname{18}
\expandafter\def\csname cvd@g2.o16.raw.od_voip_auto_c9.tpr\endcsname{50}
\expandafter\def\csname cv@g2.o16.raw.x_ffdec48_soxr16.tpr\endcsname{1}
\expandafter\def\csname cvn@g2.o16.raw.x_ffdec48_soxr16.tpr\endcsname{50}
\expandafter\def\csname cvd@g2.o16.raw.x_ffdec48_soxr16.tpr\endcsname{50}
\expandafter\def\csname cv@g2.o16.raw.x_ffenc_oddec.tpr\endcsname{0.32}
\expandafter\def\csname cvn@g2.o16.raw.x_ffenc_oddec.tpr\endcsname{16}
\expandafter\def\csname cvd@g2.o16.raw.x_ffenc_oddec.tpr\endcsname{50}
\expandafter\def\csname cv@g2.o16.raw.x_odenc_ffdec.tpr\endcsname{1}
\expandafter\def\csname cvn@g2.o16.raw.x_odenc_ffdec.tpr\endcsname{50}
\expandafter\def\csname cvd@g2.o16.raw.x_odenc_ffdec.tpr\endcsname{50}
\expandafter\def\csname cv@g2.pd.aasist5.C0.det_cb_default_tau50\endcsname{0.963}
\expandafter\def\csname cvn@g2.pd.aasist5.C0.det_cb_default_tau50\endcsname{289}
\expandafter\def\csname cvd@g2.pd.aasist5.C0.det_cb_default_tau50\endcsname{300}
\expandafter\def\csname cv@g2.pd.aasist5.C0.det_cb_default_tau90\endcsname{1}
\expandafter\def\csname cvn@g2.pd.aasist5.C0.det_cb_default_tau90\endcsname{300}
\expandafter\def\csname cvd@g2.pd.aasist5.C0.det_cb_default_tau90\endcsname{300}
\expandafter\def\csname cv@g2.pd.aasist5.C0.det_cb_pre_tau50\endcsname{0.97}
\expandafter\def\csname cvn@g2.pd.aasist5.C0.det_cb_pre_tau50\endcsname{291}
\expandafter\def\csname cvd@g2.pd.aasist5.C0.det_cb_pre_tau50\endcsname{300}
\expandafter\def\csname cv@g2.pd.aasist5.C0.det_cb_pre_tau90\endcsname{1}
\expandafter\def\csname cvn@g2.pd.aasist5.C0.det_cb_pre_tau90\endcsname{300}
\expandafter\def\csname cvd@g2.pd.aasist5.C0.det_cb_pre_tau90\endcsname{300}
\expandafter\def\csname cv@g2.pd.aasist5.C0.det_spoof_asv_tau50\endcsname{0.756}
\expandafter\def\csname cvn@g2.pd.aasist5.C0.det_spoof_asv_tau50\endcsname{295}
\expandafter\def\csname cvd@g2.pd.aasist5.C0.det_spoof_asv_tau50\endcsname{390}
\expandafter\def\csname cv@g2.pd.aasist5.C0.det_spoof_asv_tau90\endcsname{0.99}
\expandafter\def\csname cvn@g2.pd.aasist5.C0.det_spoof_asv_tau90\endcsname{386}
\expandafter\def\csname cvd@g2.pd.aasist5.C0.det_spoof_asv_tau90\endcsname{390}
\expandafter\def\csname cv@g2.pd.aasist5.C0.eer_lib_vs_cb_default\endcsname{23.7\%}
\expandafter\def\csname cvd@g2.pd.aasist5.C0.eer_lib_vs_cb_default\endcsname{300+300}
\expandafter\def\csname cv@g2.pd.aasist5.C0.eer_test\endcsname{34.1\%}
\expandafter\def\csname cvd@g2.pd.aasist5.C0.eer_test\endcsname{390+390}
\expandafter\def\csname cv@g2.pd.aasist5.C0.fpr_bonafide_asv_tau50\endcsname{0.633}
\expandafter\def\csname cvn@g2.pd.aasist5.C0.fpr_bonafide_asv_tau50\endcsname{247}
\expandafter\def\csname cvd@g2.pd.aasist5.C0.fpr_bonafide_asv_tau50\endcsname{390}
\expandafter\def\csname cv@g2.pd.aasist5.C0.fpr_bonafide_asv_tau90\endcsname{0.987}
\expandafter\def\csname cvn@g2.pd.aasist5.C0.fpr_bonafide_asv_tau90\endcsname{385}
\expandafter\def\csname cvd@g2.pd.aasist5.C0.fpr_bonafide_asv_tau90\endcsname{390}
\expandafter\def\csname cv@g2.pd.aasist5.C0.fpr_librispeech_tau50\endcsname{0.677}
\expandafter\def\csname cvn@g2.pd.aasist5.C0.fpr_librispeech_tau50\endcsname{203}
\expandafter\def\csname cvd@g2.pd.aasist5.C0.fpr_librispeech_tau50\endcsname{300}
\expandafter\def\csname cv@g2.pd.aasist5.C0.fpr_librispeech_tau90\endcsname{0.99}
\expandafter\def\csname cvn@g2.pd.aasist5.C0.fpr_librispeech_tau90\endcsname{297}
\expandafter\def\csname cvd@g2.pd.aasist5.C0.fpr_librispeech_tau90\endcsname{300}
\expandafter\def\csname cv@g2.pd.aasist5.C1b.det_cb_default_tau50\endcsname{0.993}
\expandafter\def\csname cvn@g2.pd.aasist5.C1b.det_cb_default_tau50\endcsname{298}
\expandafter\def\csname cvd@g2.pd.aasist5.C1b.det_cb_default_tau50\endcsname{300}
\expandafter\def\csname cv@g2.pd.aasist5.C1b.det_cb_default_tau90\endcsname{1}
\expandafter\def\csname cvn@g2.pd.aasist5.C1b.det_cb_default_tau90\endcsname{300}
\expandafter\def\csname cvd@g2.pd.aasist5.C1b.det_cb_default_tau90\endcsname{300}
\expandafter\def\csname cv@g2.pd.aasist5.C1b.det_cb_pre_tau50\endcsname{0.997}
\expandafter\def\csname cvn@g2.pd.aasist5.C1b.det_cb_pre_tau50\endcsname{299}
\expandafter\def\csname cvd@g2.pd.aasist5.C1b.det_cb_pre_tau50\endcsname{300}
\expandafter\def\csname cv@g2.pd.aasist5.C1b.det_cb_pre_tau90\endcsname{1}
\expandafter\def\csname cvn@g2.pd.aasist5.C1b.det_cb_pre_tau90\endcsname{300}
\expandafter\def\csname cvd@g2.pd.aasist5.C1b.det_cb_pre_tau90\endcsname{300}
\expandafter\def\csname cv@g2.pd.aasist5.C1b.det_spoof_asv_tau50\endcsname{0.939}
\expandafter\def\csname cvn@g2.pd.aasist5.C1b.det_spoof_asv_tau50\endcsname{366}
\expandafter\def\csname cvd@g2.pd.aasist5.C1b.det_spoof_asv_tau50\endcsname{390}
\expandafter\def\csname cv@g2.pd.aasist5.C1b.det_spoof_asv_tau90\endcsname{1}
\expandafter\def\csname cvn@g2.pd.aasist5.C1b.det_spoof_asv_tau90\endcsname{390}
\expandafter\def\csname cvd@g2.pd.aasist5.C1b.det_spoof_asv_tau90\endcsname{390}
\expandafter\def\csname cv@g2.pd.aasist5.C1b.eer_lib_vs_cb_default\endcsname{32.3\%}
\expandafter\def\csname cvd@g2.pd.aasist5.C1b.eer_lib_vs_cb_default\endcsname{300+300}
\expandafter\def\csname cv@g2.pd.aasist5.C1b.eer_test\endcsname{32.6\%}
\expandafter\def\csname cvd@g2.pd.aasist5.C1b.eer_test\endcsname{390+390}
\expandafter\def\csname cv@g2.pd.aasist5.C1b.fpr_bonafide_asv_tau50\endcsname{0.982}
\expandafter\def\csname cvn@g2.pd.aasist5.C1b.fpr_bonafide_asv_tau50\endcsname{383}
\expandafter\def\csname cvd@g2.pd.aasist5.C1b.fpr_bonafide_asv_tau50\endcsname{390}
\expandafter\def\csname cv@g2.pd.aasist5.C1b.fpr_bonafide_asv_tau90\endcsname{1}
\expandafter\def\csname cvn@g2.pd.aasist5.C1b.fpr_bonafide_asv_tau90\endcsname{390}
\expandafter\def\csname cvd@g2.pd.aasist5.C1b.fpr_bonafide_asv_tau90\endcsname{390}
\expandafter\def\csname cv@g2.pd.aasist5.C1b.fpr_librispeech_tau50\endcsname{0.963}
\expandafter\def\csname cvn@g2.pd.aasist5.C1b.fpr_librispeech_tau50\endcsname{289}
\expandafter\def\csname cvd@g2.pd.aasist5.C1b.fpr_librispeech_tau50\endcsname{300}
\expandafter\def\csname cv@g2.pd.aasist5.C1b.fpr_librispeech_tau90\endcsname{1}
\expandafter\def\csname cvn@g2.pd.aasist5.C1b.fpr_librispeech_tau90\endcsname{300}
\expandafter\def\csname cvd@g2.pd.aasist5.C1b.fpr_librispeech_tau90\endcsname{300}
\expandafter\def\csname cv@g2.pd.aasist5.P1+A.det_cb_default_tau50\endcsname{0.95}
\expandafter\def\csname cvn@g2.pd.aasist5.P1+A.det_cb_default_tau50\endcsname{285}
\expandafter\def\csname cvd@g2.pd.aasist5.P1+A.det_cb_default_tau50\endcsname{300}
\expandafter\def\csname cv@g2.pd.aasist5.P1+A.det_cb_default_tau90\endcsname{1}
\expandafter\def\csname cvn@g2.pd.aasist5.P1+A.det_cb_default_tau90\endcsname{300}
\expandafter\def\csname cvd@g2.pd.aasist5.P1+A.det_cb_default_tau90\endcsname{300}
\expandafter\def\csname cv@g2.pd.aasist5.P1+A.det_cb_pre_tau50\endcsname{0.967}
\expandafter\def\csname cvn@g2.pd.aasist5.P1+A.det_cb_pre_tau50\endcsname{290}
\expandafter\def\csname cvd@g2.pd.aasist5.P1+A.det_cb_pre_tau50\endcsname{300}
\expandafter\def\csname cv@g2.pd.aasist5.P1+A.det_cb_pre_tau90\endcsname{1}
\expandafter\def\csname cvn@g2.pd.aasist5.P1+A.det_cb_pre_tau90\endcsname{300}
\expandafter\def\csname cvd@g2.pd.aasist5.P1+A.det_cb_pre_tau90\endcsname{300}
\expandafter\def\csname cv@g2.pd.aasist5.P1+A.det_spoof_asv_tau50\endcsname{0.895}
\expandafter\def\csname cvn@g2.pd.aasist5.P1+A.det_spoof_asv_tau50\endcsname{349}
\expandafter\def\csname cvd@g2.pd.aasist5.P1+A.det_spoof_asv_tau50\endcsname{390}
\expandafter\def\csname cv@g2.pd.aasist5.P1+A.det_spoof_asv_tau90\endcsname{1}
\expandafter\def\csname cvn@g2.pd.aasist5.P1+A.det_spoof_asv_tau90\endcsname{390}
\expandafter\def\csname cvd@g2.pd.aasist5.P1+A.det_spoof_asv_tau90\endcsname{390}
\expandafter\def\csname cv@g2.pd.aasist5.P1+A.eer_lib_vs_cb_default\endcsname{36.0\%}
\expandafter\def\csname cvd@g2.pd.aasist5.P1+A.eer_lib_vs_cb_default\endcsname{300+300}
\expandafter\def\csname cv@g2.pd.aasist5.P1+A.eer_test\endcsname{34.4\%}
\expandafter\def\csname cvd@g2.pd.aasist5.P1+A.eer_test\endcsname{390+390}
\expandafter\def\csname cv@g2.pd.aasist5.P1+A.fpr_bonafide_asv_tau50\endcsname{0.867}
\expandafter\def\csname cvn@g2.pd.aasist5.P1+A.fpr_bonafide_asv_tau50\endcsname{338}
\expandafter\def\csname cvd@g2.pd.aasist5.P1+A.fpr_bonafide_asv_tau50\endcsname{390}
\expandafter\def\csname cv@g2.pd.aasist5.P1+A.fpr_bonafide_asv_tau90\endcsname{1}
\expandafter\def\csname cvn@g2.pd.aasist5.P1+A.fpr_bonafide_asv_tau90\endcsname{390}
\expandafter\def\csname cvd@g2.pd.aasist5.P1+A.fpr_bonafide_asv_tau90\endcsname{390}
\expandafter\def\csname cv@g2.pd.aasist5.P1+A.fpr_librispeech_tau50\endcsname{0.847}
\expandafter\def\csname cvn@g2.pd.aasist5.P1+A.fpr_librispeech_tau50\endcsname{254}
\expandafter\def\csname cvd@g2.pd.aasist5.P1+A.fpr_librispeech_tau50\endcsname{300}
\expandafter\def\csname cv@g2.pd.aasist5.P1+A.fpr_librispeech_tau90\endcsname{1}
\expandafter\def\csname cvn@g2.pd.aasist5.P1+A.fpr_librispeech_tau90\endcsname{300}
\expandafter\def\csname cvd@g2.pd.aasist5.P1+A.fpr_librispeech_tau90\endcsname{300}
\expandafter\def\csname cv@g2.pd.aasist5.P1.det_cb_default_tau50\endcsname{0.973}
\expandafter\def\csname cvn@g2.pd.aasist5.P1.det_cb_default_tau50\endcsname{292}
\expandafter\def\csname cvd@g2.pd.aasist5.P1.det_cb_default_tau50\endcsname{300}
\expandafter\def\csname cv@g2.pd.aasist5.P1.det_cb_default_tau90\endcsname{1}
\expandafter\def\csname cvn@g2.pd.aasist5.P1.det_cb_default_tau90\endcsname{300}
\expandafter\def\csname cvd@g2.pd.aasist5.P1.det_cb_default_tau90\endcsname{300}
\expandafter\def\csname cv@g2.pd.aasist5.P1.det_cb_pre_tau50\endcsname{0.983}
\expandafter\def\csname cvn@g2.pd.aasist5.P1.det_cb_pre_tau50\endcsname{295}
\expandafter\def\csname cvd@g2.pd.aasist5.P1.det_cb_pre_tau50\endcsname{300}
\expandafter\def\csname cv@g2.pd.aasist5.P1.det_cb_pre_tau90\endcsname{1}
\expandafter\def\csname cvn@g2.pd.aasist5.P1.det_cb_pre_tau90\endcsname{300}
\expandafter\def\csname cvd@g2.pd.aasist5.P1.det_cb_pre_tau90\endcsname{300}
\expandafter\def\csname cv@g2.pd.aasist5.P1.det_spoof_asv_tau50\endcsname{0.879}
\expandafter\def\csname cvn@g2.pd.aasist5.P1.det_spoof_asv_tau50\endcsname{343}
\expandafter\def\csname cvd@g2.pd.aasist5.P1.det_spoof_asv_tau50\endcsname{390}
\expandafter\def\csname cv@g2.pd.aasist5.P1.det_spoof_asv_tau90\endcsname{1}
\expandafter\def\csname cvn@g2.pd.aasist5.P1.det_spoof_asv_tau90\endcsname{390}
\expandafter\def\csname cvd@g2.pd.aasist5.P1.det_spoof_asv_tau90\endcsname{390}
\expandafter\def\csname cv@g2.pd.aasist5.P1.eer_lib_vs_cb_default\endcsname{28.3\%}
\expandafter\def\csname cvd@g2.pd.aasist5.P1.eer_lib_vs_cb_default\endcsname{300+300}
\expandafter\def\csname cv@g2.pd.aasist5.P1.eer_test\endcsname{31.8\%}
\expandafter\def\csname cvd@g2.pd.aasist5.P1.eer_test\endcsname{390+390}
\expandafter\def\csname cv@g2.pd.aasist5.P1.fpr_bonafide_asv_tau50\endcsname{0.864}
\expandafter\def\csname cvn@g2.pd.aasist5.P1.fpr_bonafide_asv_tau50\endcsname{337}
\expandafter\def\csname cvd@g2.pd.aasist5.P1.fpr_bonafide_asv_tau50\endcsname{390}
\expandafter\def\csname cv@g2.pd.aasist5.P1.fpr_bonafide_asv_tau90\endcsname{1}
\expandafter\def\csname cvn@g2.pd.aasist5.P1.fpr_bonafide_asv_tau90\endcsname{390}
\expandafter\def\csname cvd@g2.pd.aasist5.P1.fpr_bonafide_asv_tau90\endcsname{390}
\expandafter\def\csname cv@g2.pd.aasist5.P1.fpr_librispeech_tau50\endcsname{0.887}
\expandafter\def\csname cvn@g2.pd.aasist5.P1.fpr_librispeech_tau50\endcsname{266}
\expandafter\def\csname cvd@g2.pd.aasist5.P1.fpr_librispeech_tau50\endcsname{300}
\expandafter\def\csname cv@g2.pd.aasist5.P1.fpr_librispeech_tau90\endcsname{1}
\expandafter\def\csname cvn@g2.pd.aasist5.P1.fpr_librispeech_tau90\endcsname{300}
\expandafter\def\csname cvd@g2.pd.aasist5.P1.fpr_librispeech_tau90\endcsname{300}
\expandafter\def\csname cv@g2.pd.aasist5.P2+A.det_cb_default_tau50\endcsname{0.827}
\expandafter\def\csname cvn@g2.pd.aasist5.P2+A.det_cb_default_tau50\endcsname{248}
\expandafter\def\csname cvd@g2.pd.aasist5.P2+A.det_cb_default_tau50\endcsname{300}
\expandafter\def\csname cv@g2.pd.aasist5.P2+A.det_cb_default_tau90\endcsname{1}
\expandafter\def\csname cvn@g2.pd.aasist5.P2+A.det_cb_default_tau90\endcsname{300}
\expandafter\def\csname cvd@g2.pd.aasist5.P2+A.det_cb_default_tau90\endcsname{300}
\expandafter\def\csname cv@g2.pd.aasist5.P2+A.det_cb_pre_tau50\endcsname{0.863}
\expandafter\def\csname cvn@g2.pd.aasist5.P2+A.det_cb_pre_tau50\endcsname{259}
\expandafter\def\csname cvd@g2.pd.aasist5.P2+A.det_cb_pre_tau50\endcsname{300}
\expandafter\def\csname cv@g2.pd.aasist5.P2+A.det_cb_pre_tau90\endcsname{1}
\expandafter\def\csname cvn@g2.pd.aasist5.P2+A.det_cb_pre_tau90\endcsname{300}
\expandafter\def\csname cvd@g2.pd.aasist5.P2+A.det_cb_pre_tau90\endcsname{300}
\expandafter\def\csname cv@g2.pd.aasist5.P2+A.det_spoof_asv_tau50\endcsname{0.769}
\expandafter\def\csname cvn@g2.pd.aasist5.P2+A.det_spoof_asv_tau50\endcsname{300}
\expandafter\def\csname cvd@g2.pd.aasist5.P2+A.det_spoof_asv_tau50\endcsname{390}
\expandafter\def\csname cv@g2.pd.aasist5.P2+A.det_spoof_asv_tau90\endcsname{1}
\expandafter\def\csname cvn@g2.pd.aasist5.P2+A.det_spoof_asv_tau90\endcsname{390}
\expandafter\def\csname cvd@g2.pd.aasist5.P2+A.det_spoof_asv_tau90\endcsname{390}
\expandafter\def\csname cv@g2.pd.aasist5.P2+A.eer_lib_vs_cb_default\endcsname{31.7\%}
\expandafter\def\csname cvd@g2.pd.aasist5.P2+A.eer_lib_vs_cb_default\endcsname{300+300}
\expandafter\def\csname cv@g2.pd.aasist5.P2+A.eer_test\endcsname{35.6\%}
\expandafter\def\csname cvd@g2.pd.aasist5.P2+A.eer_test\endcsname{390+390}
\expandafter\def\csname cv@g2.pd.aasist5.P2+A.fpr_bonafide_asv_tau50\endcsname{0.69}
\expandafter\def\csname cvn@g2.pd.aasist5.P2+A.fpr_bonafide_asv_tau50\endcsname{269}
\expandafter\def\csname cvd@g2.pd.aasist5.P2+A.fpr_bonafide_asv_tau50\endcsname{390}
\expandafter\def\csname cv@g2.pd.aasist5.P2+A.fpr_bonafide_asv_tau90\endcsname{0.997}
\expandafter\def\csname cvn@g2.pd.aasist5.P2+A.fpr_bonafide_asv_tau90\endcsname{389}
\expandafter\def\csname cvd@g2.pd.aasist5.P2+A.fpr_bonafide_asv_tau90\endcsname{390}
\expandafter\def\csname cv@g2.pd.aasist5.P2+A.fpr_librispeech_tau50\endcsname{0.53}
\expandafter\def\csname cvn@g2.pd.aasist5.P2+A.fpr_librispeech_tau50\endcsname{159}
\expandafter\def\csname cvd@g2.pd.aasist5.P2+A.fpr_librispeech_tau50\endcsname{300}
\expandafter\def\csname cv@g2.pd.aasist5.P2+A.fpr_librispeech_tau90\endcsname{0.99}
\expandafter\def\csname cvn@g2.pd.aasist5.P2+A.fpr_librispeech_tau90\endcsname{297}
\expandafter\def\csname cvd@g2.pd.aasist5.P2+A.fpr_librispeech_tau90\endcsname{300}
\expandafter\def\csname cv@g2.pd.aasist5.P2.det_cb_default_tau50\endcsname{0.887}
\expandafter\def\csname cvn@g2.pd.aasist5.P2.det_cb_default_tau50\endcsname{266}
\expandafter\def\csname cvd@g2.pd.aasist5.P2.det_cb_default_tau50\endcsname{300}
\expandafter\def\csname cv@g2.pd.aasist5.P2.det_cb_default_tau90\endcsname{1}
\expandafter\def\csname cvn@g2.pd.aasist5.P2.det_cb_default_tau90\endcsname{300}
\expandafter\def\csname cvd@g2.pd.aasist5.P2.det_cb_default_tau90\endcsname{300}
\expandafter\def\csname cv@g2.pd.aasist5.P2.det_cb_pre_tau50\endcsname{0.92}
\expandafter\def\csname cvn@g2.pd.aasist5.P2.det_cb_pre_tau50\endcsname{276}
\expandafter\def\csname cvd@g2.pd.aasist5.P2.det_cb_pre_tau50\endcsname{300}
\expandafter\def\csname cv@g2.pd.aasist5.P2.det_cb_pre_tau90\endcsname{0.997}
\expandafter\def\csname cvn@g2.pd.aasist5.P2.det_cb_pre_tau90\endcsname{299}
\expandafter\def\csname cvd@g2.pd.aasist5.P2.det_cb_pre_tau90\endcsname{300}
\expandafter\def\csname cv@g2.pd.aasist5.P2.det_spoof_asv_tau50\endcsname{0.787}
\expandafter\def\csname cvn@g2.pd.aasist5.P2.det_spoof_asv_tau50\endcsname{307}
\expandafter\def\csname cvd@g2.pd.aasist5.P2.det_spoof_asv_tau50\endcsname{390}
\expandafter\def\csname cv@g2.pd.aasist5.P2.det_spoof_asv_tau90\endcsname{1}
\expandafter\def\csname cvn@g2.pd.aasist5.P2.det_spoof_asv_tau90\endcsname{390}
\expandafter\def\csname cvd@g2.pd.aasist5.P2.det_spoof_asv_tau90\endcsname{390}
\expandafter\def\csname cv@g2.pd.aasist5.P2.eer_lib_vs_cb_default\endcsname{27.3\%}
\expandafter\def\csname cvd@g2.pd.aasist5.P2.eer_lib_vs_cb_default\endcsname{300+300}
\expandafter\def\csname cv@g2.pd.aasist5.P2.eer_test\endcsname{35.1\%}
\expandafter\def\csname cvd@g2.pd.aasist5.P2.eer_test\endcsname{390+390}
\expandafter\def\csname cv@g2.pd.aasist5.P2.fpr_bonafide_asv_tau50\endcsname{0.633}
\expandafter\def\csname cvn@g2.pd.aasist5.P2.fpr_bonafide_asv_tau50\endcsname{247}
\expandafter\def\csname cvd@g2.pd.aasist5.P2.fpr_bonafide_asv_tau50\endcsname{390}
\expandafter\def\csname cv@g2.pd.aasist5.P2.fpr_bonafide_asv_tau90\endcsname{0.997}
\expandafter\def\csname cvn@g2.pd.aasist5.P2.fpr_bonafide_asv_tau90\endcsname{389}
\expandafter\def\csname cvd@g2.pd.aasist5.P2.fpr_bonafide_asv_tau90\endcsname{390}
\expandafter\def\csname cv@g2.pd.aasist5.P2.fpr_librispeech_tau50\endcsname{0.56}
\expandafter\def\csname cvn@g2.pd.aasist5.P2.fpr_librispeech_tau50\endcsname{168}
\expandafter\def\csname cvd@g2.pd.aasist5.P2.fpr_librispeech_tau50\endcsname{300}
\expandafter\def\csname cv@g2.pd.aasist5.P2.fpr_librispeech_tau90\endcsname{0.997}
\expandafter\def\csname cvn@g2.pd.aasist5.P2.fpr_librispeech_tau90\endcsname{299}
\expandafter\def\csname cvd@g2.pd.aasist5.P2.fpr_librispeech_tau90\endcsname{300}
\expandafter\def\csname cv@g2.pd.aasist5.P3+A.det_cb_default_tau50\endcsname{0.973}
\expandafter\def\csname cvn@g2.pd.aasist5.P3+A.det_cb_default_tau50\endcsname{292}
\expandafter\def\csname cvd@g2.pd.aasist5.P3+A.det_cb_default_tau50\endcsname{300}
\expandafter\def\csname cv@g2.pd.aasist5.P3+A.det_cb_default_tau90\endcsname{1}
\expandafter\def\csname cvn@g2.pd.aasist5.P3+A.det_cb_default_tau90\endcsname{300}
\expandafter\def\csname cvd@g2.pd.aasist5.P3+A.det_cb_default_tau90\endcsname{300}
\expandafter\def\csname cv@g2.pd.aasist5.P3+A.det_cb_pre_tau50\endcsname{0.977}
\expandafter\def\csname cvn@g2.pd.aasist5.P3+A.det_cb_pre_tau50\endcsname{293}
\expandafter\def\csname cvd@g2.pd.aasist5.P3+A.det_cb_pre_tau50\endcsname{300}
\expandafter\def\csname cv@g2.pd.aasist5.P3+A.det_cb_pre_tau90\endcsname{1}
\expandafter\def\csname cvn@g2.pd.aasist5.P3+A.det_cb_pre_tau90\endcsname{300}
\expandafter\def\csname cvd@g2.pd.aasist5.P3+A.det_cb_pre_tau90\endcsname{300}
\expandafter\def\csname cv@g2.pd.aasist5.P3+A.det_spoof_asv_tau50\endcsname{0.936}
\expandafter\def\csname cvn@g2.pd.aasist5.P3+A.det_spoof_asv_tau50\endcsname{365}
\expandafter\def\csname cvd@g2.pd.aasist5.P3+A.det_spoof_asv_tau50\endcsname{390}
\expandafter\def\csname cv@g2.pd.aasist5.P3+A.det_spoof_asv_tau90\endcsname{1}
\expandafter\def\csname cvn@g2.pd.aasist5.P3+A.det_spoof_asv_tau90\endcsname{390}
\expandafter\def\csname cvd@g2.pd.aasist5.P3+A.det_spoof_asv_tau90\endcsname{390}
\expandafter\def\csname cv@g2.pd.aasist5.P3+A.eer_lib_vs_cb_default\endcsname{39.7\%}
\expandafter\def\csname cvd@g2.pd.aasist5.P3+A.eer_lib_vs_cb_default\endcsname{300+300}
\expandafter\def\csname cv@g2.pd.aasist5.P3+A.eer_test\endcsname{34.9\%}
\expandafter\def\csname cvd@g2.pd.aasist5.P3+A.eer_test\endcsname{390+390}
\expandafter\def\csname cv@g2.pd.aasist5.P3+A.fpr_bonafide_asv_tau50\endcsname{0.949}
\expandafter\def\csname cvn@g2.pd.aasist5.P3+A.fpr_bonafide_asv_tau50\endcsname{370}
\expandafter\def\csname cvd@g2.pd.aasist5.P3+A.fpr_bonafide_asv_tau50\endcsname{390}
\expandafter\def\csname cv@g2.pd.aasist5.P3+A.fpr_bonafide_asv_tau90\endcsname{1}
\expandafter\def\csname cvn@g2.pd.aasist5.P3+A.fpr_bonafide_asv_tau90\endcsname{390}
\expandafter\def\csname cvd@g2.pd.aasist5.P3+A.fpr_bonafide_asv_tau90\endcsname{390}
\expandafter\def\csname cv@g2.pd.aasist5.P3+A.fpr_librispeech_tau50\endcsname{0.943}
\expandafter\def\csname cvn@g2.pd.aasist5.P3+A.fpr_librispeech_tau50\endcsname{283}
\expandafter\def\csname cvd@g2.pd.aasist5.P3+A.fpr_librispeech_tau50\endcsname{300}
\expandafter\def\csname cv@g2.pd.aasist5.P3+A.fpr_librispeech_tau90\endcsname{1}
\expandafter\def\csname cvn@g2.pd.aasist5.P3+A.fpr_librispeech_tau90\endcsname{300}
\expandafter\def\csname cvd@g2.pd.aasist5.P3+A.fpr_librispeech_tau90\endcsname{300}
\expandafter\def\csname cv@g2.pd.aasist5.P3.det_cb_default_tau50\endcsname{0.987}
\expandafter\def\csname cvn@g2.pd.aasist5.P3.det_cb_default_tau50\endcsname{296}
\expandafter\def\csname cvd@g2.pd.aasist5.P3.det_cb_default_tau50\endcsname{300}
\expandafter\def\csname cv@g2.pd.aasist5.P3.det_cb_default_tau90\endcsname{1}
\expandafter\def\csname cvn@g2.pd.aasist5.P3.det_cb_default_tau90\endcsname{300}
\expandafter\def\csname cvd@g2.pd.aasist5.P3.det_cb_default_tau90\endcsname{300}
\expandafter\def\csname cv@g2.pd.aasist5.P3.det_cb_pre_tau50\endcsname{0.99}
\expandafter\def\csname cvn@g2.pd.aasist5.P3.det_cb_pre_tau50\endcsname{297}
\expandafter\def\csname cvd@g2.pd.aasist5.P3.det_cb_pre_tau50\endcsname{300}
\expandafter\def\csname cv@g2.pd.aasist5.P3.det_cb_pre_tau90\endcsname{1}
\expandafter\def\csname cvn@g2.pd.aasist5.P3.det_cb_pre_tau90\endcsname{300}
\expandafter\def\csname cvd@g2.pd.aasist5.P3.det_cb_pre_tau90\endcsname{300}
\expandafter\def\csname cv@g2.pd.aasist5.P3.det_spoof_asv_tau50\endcsname{0.936}
\expandafter\def\csname cvn@g2.pd.aasist5.P3.det_spoof_asv_tau50\endcsname{365}
\expandafter\def\csname cvd@g2.pd.aasist5.P3.det_spoof_asv_tau50\endcsname{390}
\expandafter\def\csname cv@g2.pd.aasist5.P3.det_spoof_asv_tau90\endcsname{1}
\expandafter\def\csname cvn@g2.pd.aasist5.P3.det_spoof_asv_tau90\endcsname{390}
\expandafter\def\csname cvd@g2.pd.aasist5.P3.det_spoof_asv_tau90\endcsname{390}
\expandafter\def\csname cv@g2.pd.aasist5.P3.eer_lib_vs_cb_default\endcsname{36.7\%}
\expandafter\def\csname cvd@g2.pd.aasist5.P3.eer_lib_vs_cb_default\endcsname{300+300}
\expandafter\def\csname cv@g2.pd.aasist5.P3.eer_test\endcsname{32.8\%}
\expandafter\def\csname cvd@g2.pd.aasist5.P3.eer_test\endcsname{390+390}
\expandafter\def\csname cv@g2.pd.aasist5.P3.fpr_bonafide_asv_tau50\endcsname{0.931}
\expandafter\def\csname cvn@g2.pd.aasist5.P3.fpr_bonafide_asv_tau50\endcsname{363}
\expandafter\def\csname cvd@g2.pd.aasist5.P3.fpr_bonafide_asv_tau50\endcsname{390}
\expandafter\def\csname cv@g2.pd.aasist5.P3.fpr_bonafide_asv_tau90\endcsname{1}
\expandafter\def\csname cvn@g2.pd.aasist5.P3.fpr_bonafide_asv_tau90\endcsname{390}
\expandafter\def\csname cvd@g2.pd.aasist5.P3.fpr_bonafide_asv_tau90\endcsname{390}
\expandafter\def\csname cv@g2.pd.aasist5.P3.fpr_librispeech_tau50\endcsname{0.947}
\expandafter\def\csname cvn@g2.pd.aasist5.P3.fpr_librispeech_tau50\endcsname{284}
\expandafter\def\csname cvd@g2.pd.aasist5.P3.fpr_librispeech_tau50\endcsname{300}
\expandafter\def\csname cv@g2.pd.aasist5.P3.fpr_librispeech_tau90\endcsname{1}
\expandafter\def\csname cvn@g2.pd.aasist5.P3.fpr_librispeech_tau90\endcsname{300}
\expandafter\def\csname cvd@g2.pd.aasist5.P3.fpr_librispeech_tau90\endcsname{300}
\expandafter\def\csname cv@g2.pd.aasist5.P4a+A.det_cb_default_tau50\endcsname{0.95}
\expandafter\def\csname cvn@g2.pd.aasist5.P4a+A.det_cb_default_tau50\endcsname{285}
\expandafter\def\csname cvd@g2.pd.aasist5.P4a+A.det_cb_default_tau50\endcsname{300}
\expandafter\def\csname cv@g2.pd.aasist5.P4a+A.det_cb_default_tau90\endcsname{1}
\expandafter\def\csname cvn@g2.pd.aasist5.P4a+A.det_cb_default_tau90\endcsname{300}
\expandafter\def\csname cvd@g2.pd.aasist5.P4a+A.det_cb_default_tau90\endcsname{300}
\expandafter\def\csname cv@g2.pd.aasist5.P4a+A.det_cb_pre_tau50\endcsname{0.957}
\expandafter\def\csname cvn@g2.pd.aasist5.P4a+A.det_cb_pre_tau50\endcsname{287}
\expandafter\def\csname cvd@g2.pd.aasist5.P4a+A.det_cb_pre_tau50\endcsname{300}
\expandafter\def\csname cv@g2.pd.aasist5.P4a+A.det_cb_pre_tau90\endcsname{1}
\expandafter\def\csname cvn@g2.pd.aasist5.P4a+A.det_cb_pre_tau90\endcsname{300}
\expandafter\def\csname cvd@g2.pd.aasist5.P4a+A.det_cb_pre_tau90\endcsname{300}
\expandafter\def\csname cv@g2.pd.aasist5.P4a+A.det_spoof_asv_tau50\endcsname{0.92}
\expandafter\def\csname cvn@g2.pd.aasist5.P4a+A.det_spoof_asv_tau50\endcsname{359}
\expandafter\def\csname cvd@g2.pd.aasist5.P4a+A.det_spoof_asv_tau50\endcsname{390}
\expandafter\def\csname cv@g2.pd.aasist5.P4a+A.det_spoof_asv_tau90\endcsname{1}
\expandafter\def\csname cvn@g2.pd.aasist5.P4a+A.det_spoof_asv_tau90\endcsname{390}
\expandafter\def\csname cvd@g2.pd.aasist5.P4a+A.det_spoof_asv_tau90\endcsname{390}
\expandafter\def\csname cv@g2.pd.aasist5.P4a+A.eer_lib_vs_cb_default\endcsname{42.7\%}
\expandafter\def\csname cvd@g2.pd.aasist5.P4a+A.eer_lib_vs_cb_default\endcsname{300+300}
\expandafter\def\csname cv@g2.pd.aasist5.P4a+A.eer_test\endcsname{33.8\%}
\expandafter\def\csname cvd@g2.pd.aasist5.P4a+A.eer_test\endcsname{390+390}
\expandafter\def\csname cv@g2.pd.aasist5.P4a+A.fpr_bonafide_asv_tau50\endcsname{0.91}
\expandafter\def\csname cvn@g2.pd.aasist5.P4a+A.fpr_bonafide_asv_tau50\endcsname{355}
\expandafter\def\csname cvd@g2.pd.aasist5.P4a+A.fpr_bonafide_asv_tau50\endcsname{390}
\expandafter\def\csname cv@g2.pd.aasist5.P4a+A.fpr_bonafide_asv_tau90\endcsname{1}
\expandafter\def\csname cvn@g2.pd.aasist5.P4a+A.fpr_bonafide_asv_tau90\endcsname{390}
\expandafter\def\csname cvd@g2.pd.aasist5.P4a+A.fpr_bonafide_asv_tau90\endcsname{390}
\expandafter\def\csname cv@g2.pd.aasist5.P4a+A.fpr_librispeech_tau50\endcsname{0.887}
\expandafter\def\csname cvn@g2.pd.aasist5.P4a+A.fpr_librispeech_tau50\endcsname{266}
\expandafter\def\csname cvd@g2.pd.aasist5.P4a+A.fpr_librispeech_tau50\endcsname{300}
\expandafter\def\csname cv@g2.pd.aasist5.P4a+A.fpr_librispeech_tau90\endcsname{1}
\expandafter\def\csname cvn@g2.pd.aasist5.P4a+A.fpr_librispeech_tau90\endcsname{300}
\expandafter\def\csname cvd@g2.pd.aasist5.P4a+A.fpr_librispeech_tau90\endcsname{300}
\expandafter\def\csname cv@g2.pd.aasist5.P4a.det_cb_default_tau50\endcsname{0.957}
\expandafter\def\csname cvn@g2.pd.aasist5.P4a.det_cb_default_tau50\endcsname{287}
\expandafter\def\csname cvd@g2.pd.aasist5.P4a.det_cb_default_tau50\endcsname{300}
\expandafter\def\csname cv@g2.pd.aasist5.P4a.det_cb_default_tau90\endcsname{1}
\expandafter\def\csname cvn@g2.pd.aasist5.P4a.det_cb_default_tau90\endcsname{300}
\expandafter\def\csname cvd@g2.pd.aasist5.P4a.det_cb_default_tau90\endcsname{300}
\expandafter\def\csname cv@g2.pd.aasist5.P4a.det_cb_pre_tau50\endcsname{0.97}
\expandafter\def\csname cvn@g2.pd.aasist5.P4a.det_cb_pre_tau50\endcsname{291}
\expandafter\def\csname cvd@g2.pd.aasist5.P4a.det_cb_pre_tau50\endcsname{300}
\expandafter\def\csname cv@g2.pd.aasist5.P4a.det_cb_pre_tau90\endcsname{1}
\expandafter\def\csname cvn@g2.pd.aasist5.P4a.det_cb_pre_tau90\endcsname{300}
\expandafter\def\csname cvd@g2.pd.aasist5.P4a.det_cb_pre_tau90\endcsname{300}
\expandafter\def\csname cv@g2.pd.aasist5.P4a.det_spoof_asv_tau50\endcsname{0.9}
\expandafter\def\csname cvn@g2.pd.aasist5.P4a.det_spoof_asv_tau50\endcsname{351}
\expandafter\def\csname cvd@g2.pd.aasist5.P4a.det_spoof_asv_tau50\endcsname{390}
\expandafter\def\csname cv@g2.pd.aasist5.P4a.det_spoof_asv_tau90\endcsname{0.997}
\expandafter\def\csname cvn@g2.pd.aasist5.P4a.det_spoof_asv_tau90\endcsname{389}
\expandafter\def\csname cvd@g2.pd.aasist5.P4a.det_spoof_asv_tau90\endcsname{390}
\expandafter\def\csname cv@g2.pd.aasist5.P4a.eer_lib_vs_cb_default\endcsname{40.0\%}
\expandafter\def\csname cvd@g2.pd.aasist5.P4a.eer_lib_vs_cb_default\endcsname{300+300}
\expandafter\def\csname cv@g2.pd.aasist5.P4a.eer_test\endcsname{33.6\%}
\expandafter\def\csname cvd@g2.pd.aasist5.P4a.eer_test\endcsname{390+390}
\expandafter\def\csname cv@g2.pd.aasist5.P4a.fpr_bonafide_asv_tau50\endcsname{0.89}
\expandafter\def\csname cvn@g2.pd.aasist5.P4a.fpr_bonafide_asv_tau50\endcsname{347}
\expandafter\def\csname cvd@g2.pd.aasist5.P4a.fpr_bonafide_asv_tau50\endcsname{390}
\expandafter\def\csname cv@g2.pd.aasist5.P4a.fpr_bonafide_asv_tau90\endcsname{1}
\expandafter\def\csname cvn@g2.pd.aasist5.P4a.fpr_bonafide_asv_tau90\endcsname{390}
\expandafter\def\csname cvd@g2.pd.aasist5.P4a.fpr_bonafide_asv_tau90\endcsname{390}
\expandafter\def\csname cv@g2.pd.aasist5.P4a.fpr_librispeech_tau50\endcsname{0.873}
\expandafter\def\csname cvn@g2.pd.aasist5.P4a.fpr_librispeech_tau50\endcsname{262}
\expandafter\def\csname cvd@g2.pd.aasist5.P4a.fpr_librispeech_tau50\endcsname{300}
\expandafter\def\csname cv@g2.pd.aasist5.P4a.fpr_librispeech_tau90\endcsname{1}
\expandafter\def\csname cvn@g2.pd.aasist5.P4a.fpr_librispeech_tau90\endcsname{300}
\expandafter\def\csname cvd@g2.pd.aasist5.P4a.fpr_librispeech_tau90\endcsname{300}
\expandafter\def\csname cv@g2.pd.aasist5.clean.det_cb_default_tau50\endcsname{0.963}
\expandafter\def\csname cvn@g2.pd.aasist5.clean.det_cb_default_tau50\endcsname{289}
\expandafter\def\csname cvd@g2.pd.aasist5.clean.det_cb_default_tau50\endcsname{300}
\expandafter\def\csname cv@g2.pd.aasist5.clean.det_cb_default_tau90\endcsname{1}
\expandafter\def\csname cvn@g2.pd.aasist5.clean.det_cb_default_tau90\endcsname{300}
\expandafter\def\csname cvd@g2.pd.aasist5.clean.det_cb_default_tau90\endcsname{300}
\expandafter\def\csname cv@g2.pd.aasist5.clean.det_cb_pre_tau50\endcsname{0.97}
\expandafter\def\csname cvn@g2.pd.aasist5.clean.det_cb_pre_tau50\endcsname{291}
\expandafter\def\csname cvd@g2.pd.aasist5.clean.det_cb_pre_tau50\endcsname{300}
\expandafter\def\csname cv@g2.pd.aasist5.clean.det_cb_pre_tau90\endcsname{1}
\expandafter\def\csname cvn@g2.pd.aasist5.clean.det_cb_pre_tau90\endcsname{300}
\expandafter\def\csname cvd@g2.pd.aasist5.clean.det_cb_pre_tau90\endcsname{300}
\expandafter\def\csname cv@g2.pd.aasist5.clean.det_spoof_asv_tau50\endcsname{0.513}
\expandafter\def\csname cvn@g2.pd.aasist5.clean.det_spoof_asv_tau50\endcsname{200}
\expandafter\def\csname cvd@g2.pd.aasist5.clean.det_spoof_asv_tau50\endcsname{390}
\expandafter\def\csname cv@g2.pd.aasist5.clean.det_spoof_asv_tau90\endcsname{0.874}
\expandafter\def\csname cvn@g2.pd.aasist5.clean.det_spoof_asv_tau90\endcsname{341}
\expandafter\def\csname cvd@g2.pd.aasist5.clean.det_spoof_asv_tau90\endcsname{390}
\expandafter\def\csname cv@g2.pd.aasist5.clean.eer_lib_vs_cb_default\endcsname{23.7\%}
\expandafter\def\csname cvd@g2.pd.aasist5.clean.eer_lib_vs_cb_default\endcsname{300+300}
\expandafter\def\csname cv@g2.pd.aasist5.clean.eer_test\endcsname{34.4\%}
\expandafter\def\csname cvd@g2.pd.aasist5.clean.eer_test\endcsname{390+390}
\expandafter\def\csname cv@g2.pd.aasist5.clean.fpr_bonafide_asv_tau50\endcsname{0.0872}
\expandafter\def\csname cvn@g2.pd.aasist5.clean.fpr_bonafide_asv_tau50\endcsname{34}
\expandafter\def\csname cvd@g2.pd.aasist5.clean.fpr_bonafide_asv_tau50\endcsname{390}
\expandafter\def\csname cv@g2.pd.aasist5.clean.fpr_bonafide_asv_tau90\endcsname{0.805}
\expandafter\def\csname cvn@g2.pd.aasist5.clean.fpr_bonafide_asv_tau90\endcsname{314}
\expandafter\def\csname cvd@g2.pd.aasist5.clean.fpr_bonafide_asv_tau90\endcsname{390}
\expandafter\def\csname cv@g2.pd.aasist5.clean.fpr_librispeech_tau50\endcsname{0.677}
\expandafter\def\csname cvn@g2.pd.aasist5.clean.fpr_librispeech_tau50\endcsname{203}
\expandafter\def\csname cvd@g2.pd.aasist5.clean.fpr_librispeech_tau50\endcsname{300}
\expandafter\def\csname cv@g2.pd.aasist5.clean.fpr_librispeech_tau90\endcsname{0.99}
\expandafter\def\csname cvn@g2.pd.aasist5.clean.fpr_librispeech_tau90\endcsname{297}
\expandafter\def\csname cvd@g2.pd.aasist5.clean.fpr_librispeech_tau90\endcsname{300}
\expandafter\def\csname cv@g2.pd.aasist5.eer_clean_full\endcsname{34.2\%}
\expandafter\def\csname cvd@g2.pd.aasist5.eer_clean_full\endcsname{1560+1560}
\expandafter\def\csname cv@g2.pd.aasist5.eer_clean_test_eval\endcsname{34.4\%}
\expandafter\def\csname cvd@g2.pd.aasist5.eer_clean_test_eval\endcsname{390+390}
\expandafter\def\csname cv@g2.pd.aasist_l_la19.C0.det_cb_default_tau50\endcsname{0.01}
\expandafter\def\csname cvn@g2.pd.aasist_l_la19.C0.det_cb_default_tau50\endcsname{3}
\expandafter\def\csname cvd@g2.pd.aasist_l_la19.C0.det_cb_default_tau50\endcsname{300}
\expandafter\def\csname cv@g2.pd.aasist_l_la19.C0.det_cb_default_tau90\endcsname{0.257}
\expandafter\def\csname cvn@g2.pd.aasist_l_la19.C0.det_cb_default_tau90\endcsname{77}
\expandafter\def\csname cvd@g2.pd.aasist_l_la19.C0.det_cb_default_tau90\endcsname{300}
\expandafter\def\csname cv@g2.pd.aasist_l_la19.C0.det_cb_pre_tau50\endcsname{0.01}
\expandafter\def\csname cvn@g2.pd.aasist_l_la19.C0.det_cb_pre_tau50\endcsname{3}
\expandafter\def\csname cvd@g2.pd.aasist_l_la19.C0.det_cb_pre_tau50\endcsname{300}
\expandafter\def\csname cv@g2.pd.aasist_l_la19.C0.det_cb_pre_tau90\endcsname{0.223}
\expandafter\def\csname cvn@g2.pd.aasist_l_la19.C0.det_cb_pre_tau90\endcsname{67}
\expandafter\def\csname cvd@g2.pd.aasist_l_la19.C0.det_cb_pre_tau90\endcsname{300}
\expandafter\def\csname cv@g2.pd.aasist_l_la19.C0.det_spoof_asv_tau50\endcsname{0.292}
\expandafter\def\csname cvn@g2.pd.aasist_l_la19.C0.det_spoof_asv_tau50\endcsname{114}
\expandafter\def\csname cvd@g2.pd.aasist_l_la19.C0.det_spoof_asv_tau50\endcsname{390}
\expandafter\def\csname cv@g2.pd.aasist_l_la19.C0.det_spoof_asv_tau90\endcsname{0.749}
\expandafter\def\csname cvn@g2.pd.aasist_l_la19.C0.det_spoof_asv_tau90\endcsname{292}
\expandafter\def\csname cvd@g2.pd.aasist_l_la19.C0.det_spoof_asv_tau90\endcsname{390}
\expandafter\def\csname cv@g2.pd.aasist_l_la19.C0.eer_lib_vs_cb_default\endcsname{43.3\%}
\expandafter\def\csname cvd@g2.pd.aasist_l_la19.C0.eer_lib_vs_cb_default\endcsname{300+300}
\expandafter\def\csname cv@g2.pd.aasist_l_la19.C0.eer_test\endcsname{5.6\%}
\expandafter\def\csname cvd@g2.pd.aasist_l_la19.C0.eer_test\endcsname{390+390}
\expandafter\def\csname cv@g2.pd.aasist_l_la19.C0.fpr_bonafide_asv_tau50\endcsname{0}
\expandafter\def\csname cvn@g2.pd.aasist_l_la19.C0.fpr_bonafide_asv_tau50\endcsname{0}
\expandafter\def\csname cvd@g2.pd.aasist_l_la19.C0.fpr_bonafide_asv_tau50\endcsname{390}
\expandafter\def\csname cv@g2.pd.aasist_l_la19.C0.fpr_bonafide_asv_tau90\endcsname{0.0077}
\expandafter\def\csname cvn@g2.pd.aasist_l_la19.C0.fpr_bonafide_asv_tau90\endcsname{3}
\expandafter\def\csname cvd@g2.pd.aasist_l_la19.C0.fpr_bonafide_asv_tau90\endcsname{390}
\expandafter\def\csname cv@g2.pd.aasist_l_la19.C0.fpr_librispeech_tau50\endcsname{0}
\expandafter\def\csname cvn@g2.pd.aasist_l_la19.C0.fpr_librispeech_tau50\endcsname{0}
\expandafter\def\csname cvd@g2.pd.aasist_l_la19.C0.fpr_librispeech_tau50\endcsname{300}
\expandafter\def\csname cv@g2.pd.aasist_l_la19.C0.fpr_librispeech_tau90\endcsname{0.183}
\expandafter\def\csname cvn@g2.pd.aasist_l_la19.C0.fpr_librispeech_tau90\endcsname{55}
\expandafter\def\csname cvd@g2.pd.aasist_l_la19.C0.fpr_librispeech_tau90\endcsname{300}
\expandafter\def\csname cv@g2.pd.aasist_l_la19.C1b.det_cb_default_tau50\endcsname{0.0367}
\expandafter\def\csname cvn@g2.pd.aasist_l_la19.C1b.det_cb_default_tau50\endcsname{11}
\expandafter\def\csname cvd@g2.pd.aasist_l_la19.C1b.det_cb_default_tau50\endcsname{300}
\expandafter\def\csname cv@g2.pd.aasist_l_la19.C1b.det_cb_default_tau90\endcsname{0.477}
\expandafter\def\csname cvn@g2.pd.aasist_l_la19.C1b.det_cb_default_tau90\endcsname{143}
\expandafter\def\csname cvd@g2.pd.aasist_l_la19.C1b.det_cb_default_tau90\endcsname{300}
\expandafter\def\csname cv@g2.pd.aasist_l_la19.C1b.det_cb_pre_tau50\endcsname{0.0167}
\expandafter\def\csname cvn@g2.pd.aasist_l_la19.C1b.det_cb_pre_tau50\endcsname{5}
\expandafter\def\csname cvd@g2.pd.aasist_l_la19.C1b.det_cb_pre_tau50\endcsname{300}
\expandafter\def\csname cv@g2.pd.aasist_l_la19.C1b.det_cb_pre_tau90\endcsname{0.38}
\expandafter\def\csname cvn@g2.pd.aasist_l_la19.C1b.det_cb_pre_tau90\endcsname{114}
\expandafter\def\csname cvd@g2.pd.aasist_l_la19.C1b.det_cb_pre_tau90\endcsname{300}
\expandafter\def\csname cv@g2.pd.aasist_l_la19.C1b.det_spoof_asv_tau50\endcsname{0.354}
\expandafter\def\csname cvn@g2.pd.aasist_l_la19.C1b.det_spoof_asv_tau50\endcsname{138}
\expandafter\def\csname cvd@g2.pd.aasist_l_la19.C1b.det_spoof_asv_tau50\endcsname{390}
\expandafter\def\csname cv@g2.pd.aasist_l_la19.C1b.det_spoof_asv_tau90\endcsname{0.849}
\expandafter\def\csname cvn@g2.pd.aasist_l_la19.C1b.det_spoof_asv_tau90\endcsname{331}
\expandafter\def\csname cvd@g2.pd.aasist_l_la19.C1b.det_spoof_asv_tau90\endcsname{390}
\expandafter\def\csname cv@g2.pd.aasist_l_la19.C1b.eer_lib_vs_cb_default\endcsname{42.7\%}
\expandafter\def\csname cvd@g2.pd.aasist_l_la19.C1b.eer_lib_vs_cb_default\endcsname{300+300}
\expandafter\def\csname cv@g2.pd.aasist_l_la19.C1b.eer_test\endcsname{6.9\%}
\expandafter\def\csname cvd@g2.pd.aasist_l_la19.C1b.eer_test\endcsname{390+390}
\expandafter\def\csname cv@g2.pd.aasist_l_la19.C1b.fpr_bonafide_asv_tau50\endcsname{0}
\expandafter\def\csname cvn@g2.pd.aasist_l_la19.C1b.fpr_bonafide_asv_tau50\endcsname{0}
\expandafter\def\csname cvd@g2.pd.aasist_l_la19.C1b.fpr_bonafide_asv_tau50\endcsname{390}
\expandafter\def\csname cv@g2.pd.aasist_l_la19.C1b.fpr_bonafide_asv_tau90\endcsname{0.0256}
\expandafter\def\csname cvn@g2.pd.aasist_l_la19.C1b.fpr_bonafide_asv_tau90\endcsname{10}
\expandafter\def\csname cvd@g2.pd.aasist_l_la19.C1b.fpr_bonafide_asv_tau90\endcsname{390}
\expandafter\def\csname cv@g2.pd.aasist_l_la19.C1b.fpr_librispeech_tau50\endcsname{0.0133}
\expandafter\def\csname cvn@g2.pd.aasist_l_la19.C1b.fpr_librispeech_tau50\endcsname{4}
\expandafter\def\csname cvd@g2.pd.aasist_l_la19.C1b.fpr_librispeech_tau50\endcsname{300}
\expandafter\def\csname cv@g2.pd.aasist_l_la19.C1b.fpr_librispeech_tau90\endcsname{0.353}
\expandafter\def\csname cvn@g2.pd.aasist_l_la19.C1b.fpr_librispeech_tau90\endcsname{106}
\expandafter\def\csname cvd@g2.pd.aasist_l_la19.C1b.fpr_librispeech_tau90\endcsname{300}
\expandafter\def\csname cv@g2.pd.aasist_l_la19.P1+A.det_cb_default_tau50\endcsname{0.0767}
\expandafter\def\csname cvn@g2.pd.aasist_l_la19.P1+A.det_cb_default_tau50\endcsname{23}
\expandafter\def\csname cvd@g2.pd.aasist_l_la19.P1+A.det_cb_default_tau50\endcsname{300}
\expandafter\def\csname cv@g2.pd.aasist_l_la19.P1+A.det_cb_default_tau90\endcsname{0.617}
\expandafter\def\csname cvn@g2.pd.aasist_l_la19.P1+A.det_cb_default_tau90\endcsname{185}
\expandafter\def\csname cvd@g2.pd.aasist_l_la19.P1+A.det_cb_default_tau90\endcsname{300}
\expandafter\def\csname cv@g2.pd.aasist_l_la19.P1+A.det_cb_pre_tau50\endcsname{0.0667}
\expandafter\def\csname cvn@g2.pd.aasist_l_la19.P1+A.det_cb_pre_tau50\endcsname{20}
\expandafter\def\csname cvd@g2.pd.aasist_l_la19.P1+A.det_cb_pre_tau50\endcsname{300}
\expandafter\def\csname cv@g2.pd.aasist_l_la19.P1+A.det_cb_pre_tau90\endcsname{0.583}
\expandafter\def\csname cvn@g2.pd.aasist_l_la19.P1+A.det_cb_pre_tau90\endcsname{175}
\expandafter\def\csname cvd@g2.pd.aasist_l_la19.P1+A.det_cb_pre_tau90\endcsname{300}
\expandafter\def\csname cv@g2.pd.aasist_l_la19.P1+A.det_spoof_asv_tau50\endcsname{0.418}
\expandafter\def\csname cvn@g2.pd.aasist_l_la19.P1+A.det_spoof_asv_tau50\endcsname{163}
\expandafter\def\csname cvd@g2.pd.aasist_l_la19.P1+A.det_spoof_asv_tau50\endcsname{390}
\expandafter\def\csname cv@g2.pd.aasist_l_la19.P1+A.det_spoof_asv_tau90\endcsname{0.897}
\expandafter\def\csname cvn@g2.pd.aasist_l_la19.P1+A.det_spoof_asv_tau90\endcsname{350}
\expandafter\def\csname cvd@g2.pd.aasist_l_la19.P1+A.det_spoof_asv_tau90\endcsname{390}
\expandafter\def\csname cv@g2.pd.aasist_l_la19.P1+A.eer_lib_vs_cb_default\endcsname{41.3\%}
\expandafter\def\csname cvd@g2.pd.aasist_l_la19.P1+A.eer_lib_vs_cb_default\endcsname{300+300}
\expandafter\def\csname cv@g2.pd.aasist_l_la19.P1+A.eer_test\endcsname{9.0\%}
\expandafter\def\csname cvd@g2.pd.aasist_l_la19.P1+A.eer_test\endcsname{390+390}
\expandafter\def\csname cv@g2.pd.aasist_l_la19.P1+A.fpr_bonafide_asv_tau50\endcsname{0}
\expandafter\def\csname cvn@g2.pd.aasist_l_la19.P1+A.fpr_bonafide_asv_tau50\endcsname{0}
\expandafter\def\csname cvd@g2.pd.aasist_l_la19.P1+A.fpr_bonafide_asv_tau50\endcsname{390}
\expandafter\def\csname cv@g2.pd.aasist_l_la19.P1+A.fpr_bonafide_asv_tau90\endcsname{0.0769}
\expandafter\def\csname cvn@g2.pd.aasist_l_la19.P1+A.fpr_bonafide_asv_tau90\endcsname{30}
\expandafter\def\csname cvd@g2.pd.aasist_l_la19.P1+A.fpr_bonafide_asv_tau90\endcsname{390}
\expandafter\def\csname cv@g2.pd.aasist_l_la19.P1+A.fpr_librispeech_tau50\endcsname{0.0367}
\expandafter\def\csname cvn@g2.pd.aasist_l_la19.P1+A.fpr_librispeech_tau50\endcsname{11}
\expandafter\def\csname cvd@g2.pd.aasist_l_la19.P1+A.fpr_librispeech_tau50\endcsname{300}
\expandafter\def\csname cv@g2.pd.aasist_l_la19.P1+A.fpr_librispeech_tau90\endcsname{0.423}
\expandafter\def\csname cvn@g2.pd.aasist_l_la19.P1+A.fpr_librispeech_tau90\endcsname{127}
\expandafter\def\csname cvd@g2.pd.aasist_l_la19.P1+A.fpr_librispeech_tau90\endcsname{300}
\expandafter\def\csname cv@g2.pd.aasist_l_la19.P1.det_cb_default_tau50\endcsname{0.0433}
\expandafter\def\csname cvn@g2.pd.aasist_l_la19.P1.det_cb_default_tau50\endcsname{13}
\expandafter\def\csname cvd@g2.pd.aasist_l_la19.P1.det_cb_default_tau50\endcsname{300}
\expandafter\def\csname cv@g2.pd.aasist_l_la19.P1.det_cb_default_tau90\endcsname{0.463}
\expandafter\def\csname cvn@g2.pd.aasist_l_la19.P1.det_cb_default_tau90\endcsname{139}
\expandafter\def\csname cvd@g2.pd.aasist_l_la19.P1.det_cb_default_tau90\endcsname{300}
\expandafter\def\csname cv@g2.pd.aasist_l_la19.P1.det_cb_pre_tau50\endcsname{0.0333}
\expandafter\def\csname cvn@g2.pd.aasist_l_la19.P1.det_cb_pre_tau50\endcsname{10}
\expandafter\def\csname cvd@g2.pd.aasist_l_la19.P1.det_cb_pre_tau50\endcsname{300}
\expandafter\def\csname cv@g2.pd.aasist_l_la19.P1.det_cb_pre_tau90\endcsname{0.407}
\expandafter\def\csname cvn@g2.pd.aasist_l_la19.P1.det_cb_pre_tau90\endcsname{122}
\expandafter\def\csname cvd@g2.pd.aasist_l_la19.P1.det_cb_pre_tau90\endcsname{300}
\expandafter\def\csname cv@g2.pd.aasist_l_la19.P1.det_spoof_asv_tau50\endcsname{0.377}
\expandafter\def\csname cvn@g2.pd.aasist_l_la19.P1.det_spoof_asv_tau50\endcsname{147}
\expandafter\def\csname cvd@g2.pd.aasist_l_la19.P1.det_spoof_asv_tau50\endcsname{390}
\expandafter\def\csname cv@g2.pd.aasist_l_la19.P1.det_spoof_asv_tau90\endcsname{0.851}
\expandafter\def\csname cvn@g2.pd.aasist_l_la19.P1.det_spoof_asv_tau90\endcsname{332}
\expandafter\def\csname cvd@g2.pd.aasist_l_la19.P1.det_spoof_asv_tau90\endcsname{390}
\expandafter\def\csname cv@g2.pd.aasist_l_la19.P1.eer_lib_vs_cb_default\endcsname{42.7\%}
\expandafter\def\csname cvd@g2.pd.aasist_l_la19.P1.eer_lib_vs_cb_default\endcsname{300+300}
\expandafter\def\csname cv@g2.pd.aasist_l_la19.P1.eer_test\endcsname{9.7\%}
\expandafter\def\csname cvd@g2.pd.aasist_l_la19.P1.eer_test\endcsname{390+390}
\expandafter\def\csname cv@g2.pd.aasist_l_la19.P1.fpr_bonafide_asv_tau50\endcsname{0}
\expandafter\def\csname cvn@g2.pd.aasist_l_la19.P1.fpr_bonafide_asv_tau50\endcsname{0}
\expandafter\def\csname cvd@g2.pd.aasist_l_la19.P1.fpr_bonafide_asv_tau50\endcsname{390}
\expandafter\def\csname cv@g2.pd.aasist_l_la19.P1.fpr_bonafide_asv_tau90\endcsname{0.0513}
\expandafter\def\csname cvn@g2.pd.aasist_l_la19.P1.fpr_bonafide_asv_tau90\endcsname{20}
\expandafter\def\csname cvd@g2.pd.aasist_l_la19.P1.fpr_bonafide_asv_tau90\endcsname{390}
\expandafter\def\csname cv@g2.pd.aasist_l_la19.P1.fpr_librispeech_tau50\endcsname{0.02}
\expandafter\def\csname cvn@g2.pd.aasist_l_la19.P1.fpr_librispeech_tau50\endcsname{6}
\expandafter\def\csname cvd@g2.pd.aasist_l_la19.P1.fpr_librispeech_tau50\endcsname{300}
\expandafter\def\csname cv@g2.pd.aasist_l_la19.P1.fpr_librispeech_tau90\endcsname{0.313}
\expandafter\def\csname cvn@g2.pd.aasist_l_la19.P1.fpr_librispeech_tau90\endcsname{94}
\expandafter\def\csname cvd@g2.pd.aasist_l_la19.P1.fpr_librispeech_tau90\endcsname{300}
\expandafter\def\csname cv@g2.pd.aasist_l_la19.P2+A.det_cb_default_tau50\endcsname{0.09}
\expandafter\def\csname cvn@g2.pd.aasist_l_la19.P2+A.det_cb_default_tau50\endcsname{27}
\expandafter\def\csname cvd@g2.pd.aasist_l_la19.P2+A.det_cb_default_tau50\endcsname{300}
\expandafter\def\csname cv@g2.pd.aasist_l_la19.P2+A.det_cb_default_tau90\endcsname{0.593}
\expandafter\def\csname cvn@g2.pd.aasist_l_la19.P2+A.det_cb_default_tau90\endcsname{178}
\expandafter\def\csname cvd@g2.pd.aasist_l_la19.P2+A.det_cb_default_tau90\endcsname{300}
\expandafter\def\csname cv@g2.pd.aasist_l_la19.P2+A.det_cb_pre_tau50\endcsname{0.07}
\expandafter\def\csname cvn@g2.pd.aasist_l_la19.P2+A.det_cb_pre_tau50\endcsname{21}
\expandafter\def\csname cvd@g2.pd.aasist_l_la19.P2+A.det_cb_pre_tau50\endcsname{300}
\expandafter\def\csname cv@g2.pd.aasist_l_la19.P2+A.det_cb_pre_tau90\endcsname{0.557}
\expandafter\def\csname cvn@g2.pd.aasist_l_la19.P2+A.det_cb_pre_tau90\endcsname{167}
\expandafter\def\csname cvd@g2.pd.aasist_l_la19.P2+A.det_cb_pre_tau90\endcsname{300}
\expandafter\def\csname cv@g2.pd.aasist_l_la19.P2+A.det_spoof_asv_tau50\endcsname{0.454}
\expandafter\def\csname cvn@g2.pd.aasist_l_la19.P2+A.det_spoof_asv_tau50\endcsname{177}
\expandafter\def\csname cvd@g2.pd.aasist_l_la19.P2+A.det_spoof_asv_tau50\endcsname{390}
\expandafter\def\csname cv@g2.pd.aasist_l_la19.P2+A.det_spoof_asv_tau90\endcsname{0.856}
\expandafter\def\csname cvn@g2.pd.aasist_l_la19.P2+A.det_spoof_asv_tau90\endcsname{334}
\expandafter\def\csname cvd@g2.pd.aasist_l_la19.P2+A.det_spoof_asv_tau90\endcsname{390}
\expandafter\def\csname cv@g2.pd.aasist_l_la19.P2+A.eer_lib_vs_cb_default\endcsname{43.0\%}
\expandafter\def\csname cvd@g2.pd.aasist_l_la19.P2+A.eer_lib_vs_cb_default\endcsname{300+300}
\expandafter\def\csname cv@g2.pd.aasist_l_la19.P2+A.eer_test\endcsname{12.3\%}
\expandafter\def\csname cvd@g2.pd.aasist_l_la19.P2+A.eer_test\endcsname{390+390}
\expandafter\def\csname cv@g2.pd.aasist_l_la19.P2+A.fpr_bonafide_asv_tau50\endcsname{0}
\expandafter\def\csname cvn@g2.pd.aasist_l_la19.P2+A.fpr_bonafide_asv_tau50\endcsname{0}
\expandafter\def\csname cvd@g2.pd.aasist_l_la19.P2+A.fpr_bonafide_asv_tau50\endcsname{390}
\expandafter\def\csname cv@g2.pd.aasist_l_la19.P2+A.fpr_bonafide_asv_tau90\endcsname{0.103}
\expandafter\def\csname cvn@g2.pd.aasist_l_la19.P2+A.fpr_bonafide_asv_tau90\endcsname{40}
\expandafter\def\csname cvd@g2.pd.aasist_l_la19.P2+A.fpr_bonafide_asv_tau90\endcsname{390}
\expandafter\def\csname cv@g2.pd.aasist_l_la19.P2+A.fpr_librispeech_tau50\endcsname{0.0167}
\expandafter\def\csname cvn@g2.pd.aasist_l_la19.P2+A.fpr_librispeech_tau50\endcsname{5}
\expandafter\def\csname cvd@g2.pd.aasist_l_la19.P2+A.fpr_librispeech_tau50\endcsname{300}
\expandafter\def\csname cv@g2.pd.aasist_l_la19.P2+A.fpr_librispeech_tau90\endcsname{0.45}
\expandafter\def\csname cvn@g2.pd.aasist_l_la19.P2+A.fpr_librispeech_tau90\endcsname{135}
\expandafter\def\csname cvd@g2.pd.aasist_l_la19.P2+A.fpr_librispeech_tau90\endcsname{300}
\expandafter\def\csname cv@g2.pd.aasist_l_la19.P2.det_cb_default_tau50\endcsname{0.0433}
\expandafter\def\csname cvn@g2.pd.aasist_l_la19.P2.det_cb_default_tau50\endcsname{13}
\expandafter\def\csname cvd@g2.pd.aasist_l_la19.P2.det_cb_default_tau50\endcsname{300}
\expandafter\def\csname cv@g2.pd.aasist_l_la19.P2.det_cb_default_tau90\endcsname{0.417}
\expandafter\def\csname cvn@g2.pd.aasist_l_la19.P2.det_cb_default_tau90\endcsname{125}
\expandafter\def\csname cvd@g2.pd.aasist_l_la19.P2.det_cb_default_tau90\endcsname{300}
\expandafter\def\csname cv@g2.pd.aasist_l_la19.P2.det_cb_pre_tau50\endcsname{0.0367}
\expandafter\def\csname cvn@g2.pd.aasist_l_la19.P2.det_cb_pre_tau50\endcsname{11}
\expandafter\def\csname cvd@g2.pd.aasist_l_la19.P2.det_cb_pre_tau50\endcsname{300}
\expandafter\def\csname cv@g2.pd.aasist_l_la19.P2.det_cb_pre_tau90\endcsname{0.39}
\expandafter\def\csname cvn@g2.pd.aasist_l_la19.P2.det_cb_pre_tau90\endcsname{117}
\expandafter\def\csname cvd@g2.pd.aasist_l_la19.P2.det_cb_pre_tau90\endcsname{300}
\expandafter\def\csname cv@g2.pd.aasist_l_la19.P2.det_spoof_asv_tau50\endcsname{0.392}
\expandafter\def\csname cvn@g2.pd.aasist_l_la19.P2.det_spoof_asv_tau50\endcsname{153}
\expandafter\def\csname cvd@g2.pd.aasist_l_la19.P2.det_spoof_asv_tau50\endcsname{390}
\expandafter\def\csname cv@g2.pd.aasist_l_la19.P2.det_spoof_asv_tau90\endcsname{0.823}
\expandafter\def\csname cvn@g2.pd.aasist_l_la19.P2.det_spoof_asv_tau90\endcsname{321}
\expandafter\def\csname cvd@g2.pd.aasist_l_la19.P2.det_spoof_asv_tau90\endcsname{390}
\expandafter\def\csname cv@g2.pd.aasist_l_la19.P2.eer_lib_vs_cb_default\endcsname{43.0\%}
\expandafter\def\csname cvd@g2.pd.aasist_l_la19.P2.eer_lib_vs_cb_default\endcsname{300+300}
\expandafter\def\csname cv@g2.pd.aasist_l_la19.P2.eer_test\endcsname{10.3\%}
\expandafter\def\csname cvd@g2.pd.aasist_l_la19.P2.eer_test\endcsname{390+390}
\expandafter\def\csname cv@g2.pd.aasist_l_la19.P2.fpr_bonafide_asv_tau50\endcsname{0}
\expandafter\def\csname cvn@g2.pd.aasist_l_la19.P2.fpr_bonafide_asv_tau50\endcsname{0}
\expandafter\def\csname cvd@g2.pd.aasist_l_la19.P2.fpr_bonafide_asv_tau50\endcsname{390}
\expandafter\def\csname cv@g2.pd.aasist_l_la19.P2.fpr_bonafide_asv_tau90\endcsname{0.0538}
\expandafter\def\csname cvn@g2.pd.aasist_l_la19.P2.fpr_bonafide_asv_tau90\endcsname{21}
\expandafter\def\csname cvd@g2.pd.aasist_l_la19.P2.fpr_bonafide_asv_tau90\endcsname{390}
\expandafter\def\csname cv@g2.pd.aasist_l_la19.P2.fpr_librispeech_tau50\endcsname{0.0167}
\expandafter\def\csname cvn@g2.pd.aasist_l_la19.P2.fpr_librispeech_tau50\endcsname{5}
\expandafter\def\csname cvd@g2.pd.aasist_l_la19.P2.fpr_librispeech_tau50\endcsname{300}
\expandafter\def\csname cv@g2.pd.aasist_l_la19.P2.fpr_librispeech_tau90\endcsname{0.29}
\expandafter\def\csname cvn@g2.pd.aasist_l_la19.P2.fpr_librispeech_tau90\endcsname{87}
\expandafter\def\csname cvd@g2.pd.aasist_l_la19.P2.fpr_librispeech_tau90\endcsname{300}
\expandafter\def\csname cv@g2.pd.aasist_l_la19.P3+A.det_cb_default_tau50\endcsname{0.223}
\expandafter\def\csname cvn@g2.pd.aasist_l_la19.P3+A.det_cb_default_tau50\endcsname{67}
\expandafter\def\csname cvd@g2.pd.aasist_l_la19.P3+A.det_cb_default_tau50\endcsname{300}
\expandafter\def\csname cv@g2.pd.aasist_l_la19.P3+A.det_cb_default_tau90\endcsname{0.87}
\expandafter\def\csname cvn@g2.pd.aasist_l_la19.P3+A.det_cb_default_tau90\endcsname{261}
\expandafter\def\csname cvd@g2.pd.aasist_l_la19.P3+A.det_cb_default_tau90\endcsname{300}
\expandafter\def\csname cv@g2.pd.aasist_l_la19.P3+A.det_cb_pre_tau50\endcsname{0.17}
\expandafter\def\csname cvn@g2.pd.aasist_l_la19.P3+A.det_cb_pre_tau50\endcsname{51}
\expandafter\def\csname cvd@g2.pd.aasist_l_la19.P3+A.det_cb_pre_tau50\endcsname{300}
\expandafter\def\csname cv@g2.pd.aasist_l_la19.P3+A.det_cb_pre_tau90\endcsname{0.817}
\expandafter\def\csname cvn@g2.pd.aasist_l_la19.P3+A.det_cb_pre_tau90\endcsname{245}
\expandafter\def\csname cvd@g2.pd.aasist_l_la19.P3+A.det_cb_pre_tau90\endcsname{300}
\expandafter\def\csname cv@g2.pd.aasist_l_la19.P3+A.det_spoof_asv_tau50\endcsname{0.536}
\expandafter\def\csname cvn@g2.pd.aasist_l_la19.P3+A.det_spoof_asv_tau50\endcsname{209}
\expandafter\def\csname cvd@g2.pd.aasist_l_la19.P3+A.det_spoof_asv_tau50\endcsname{390}
\expandafter\def\csname cv@g2.pd.aasist_l_la19.P3+A.det_spoof_asv_tau90\endcsname{0.946}
\expandafter\def\csname cvn@g2.pd.aasist_l_la19.P3+A.det_spoof_asv_tau90\endcsname{369}
\expandafter\def\csname cvd@g2.pd.aasist_l_la19.P3+A.det_spoof_asv_tau90\endcsname{390}
\expandafter\def\csname cv@g2.pd.aasist_l_la19.P3+A.eer_lib_vs_cb_default\endcsname{40.7\%}
\expandafter\def\csname cvd@g2.pd.aasist_l_la19.P3+A.eer_lib_vs_cb_default\endcsname{300+300}
\expandafter\def\csname cv@g2.pd.aasist_l_la19.P3+A.eer_test\endcsname{9.7\%}
\expandafter\def\csname cvd@g2.pd.aasist_l_la19.P3+A.eer_test\endcsname{390+390}
\expandafter\def\csname cv@g2.pd.aasist_l_la19.P3+A.fpr_bonafide_asv_tau50\endcsname{0.0026}
\expandafter\def\csname cvn@g2.pd.aasist_l_la19.P3+A.fpr_bonafide_asv_tau50\endcsname{1}
\expandafter\def\csname cvd@g2.pd.aasist_l_la19.P3+A.fpr_bonafide_asv_tau50\endcsname{390}
\expandafter\def\csname cv@g2.pd.aasist_l_la19.P3+A.fpr_bonafide_asv_tau90\endcsname{0.195}
\expandafter\def\csname cvn@g2.pd.aasist_l_la19.P3+A.fpr_bonafide_asv_tau90\endcsname{76}
\expandafter\def\csname cvd@g2.pd.aasist_l_la19.P3+A.fpr_bonafide_asv_tau90\endcsname{390}
\expandafter\def\csname cv@g2.pd.aasist_l_la19.P3+A.fpr_librispeech_tau50\endcsname{0.0833}
\expandafter\def\csname cvn@g2.pd.aasist_l_la19.P3+A.fpr_librispeech_tau50\endcsname{25}
\expandafter\def\csname cvd@g2.pd.aasist_l_la19.P3+A.fpr_librispeech_tau50\endcsname{300}
\expandafter\def\csname cv@g2.pd.aasist_l_la19.P3+A.fpr_librispeech_tau90\endcsname{0.723}
\expandafter\def\csname cvn@g2.pd.aasist_l_la19.P3+A.fpr_librispeech_tau90\endcsname{217}
\expandafter\def\csname cvd@g2.pd.aasist_l_la19.P3+A.fpr_librispeech_tau90\endcsname{300}
\expandafter\def\csname cv@g2.pd.aasist_l_la19.P3.det_cb_default_tau50\endcsname{0.12}
\expandafter\def\csname cvn@g2.pd.aasist_l_la19.P3.det_cb_default_tau50\endcsname{36}
\expandafter\def\csname cvd@g2.pd.aasist_l_la19.P3.det_cb_default_tau50\endcsname{300}
\expandafter\def\csname cv@g2.pd.aasist_l_la19.P3.det_cb_default_tau90\endcsname{0.743}
\expandafter\def\csname cvn@g2.pd.aasist_l_la19.P3.det_cb_default_tau90\endcsname{223}
\expandafter\def\csname cvd@g2.pd.aasist_l_la19.P3.det_cb_default_tau90\endcsname{300}
\expandafter\def\csname cv@g2.pd.aasist_l_la19.P3.det_cb_pre_tau50\endcsname{0.0933}
\expandafter\def\csname cvn@g2.pd.aasist_l_la19.P3.det_cb_pre_tau50\endcsname{28}
\expandafter\def\csname cvd@g2.pd.aasist_l_la19.P3.det_cb_pre_tau50\endcsname{300}
\expandafter\def\csname cv@g2.pd.aasist_l_la19.P3.det_cb_pre_tau90\endcsname{0.65}
\expandafter\def\csname cvn@g2.pd.aasist_l_la19.P3.det_cb_pre_tau90\endcsname{195}
\expandafter\def\csname cvd@g2.pd.aasist_l_la19.P3.det_cb_pre_tau90\endcsname{300}
\expandafter\def\csname cv@g2.pd.aasist_l_la19.P3.det_spoof_asv_tau50\endcsname{0.477}
\expandafter\def\csname cvn@g2.pd.aasist_l_la19.P3.det_spoof_asv_tau50\endcsname{186}
\expandafter\def\csname cvd@g2.pd.aasist_l_la19.P3.det_spoof_asv_tau50\endcsname{390}
\expandafter\def\csname cv@g2.pd.aasist_l_la19.P3.det_spoof_asv_tau90\endcsname{0.923}
\expandafter\def\csname cvn@g2.pd.aasist_l_la19.P3.det_spoof_asv_tau90\endcsname{360}
\expandafter\def\csname cvd@g2.pd.aasist_l_la19.P3.det_spoof_asv_tau90\endcsname{390}
\expandafter\def\csname cv@g2.pd.aasist_l_la19.P3.eer_lib_vs_cb_default\endcsname{41.0\%}
\expandafter\def\csname cvd@g2.pd.aasist_l_la19.P3.eer_lib_vs_cb_default\endcsname{300+300}
\expandafter\def\csname cv@g2.pd.aasist_l_la19.P3.eer_test\endcsname{9.2\%}
\expandafter\def\csname cvd@g2.pd.aasist_l_la19.P3.eer_test\endcsname{390+390}
\expandafter\def\csname cv@g2.pd.aasist_l_la19.P3.fpr_bonafide_asv_tau50\endcsname{0.0026}
\expandafter\def\csname cvn@g2.pd.aasist_l_la19.P3.fpr_bonafide_asv_tau50\endcsname{1}
\expandafter\def\csname cvd@g2.pd.aasist_l_la19.P3.fpr_bonafide_asv_tau50\endcsname{390}
\expandafter\def\csname cv@g2.pd.aasist_l_la19.P3.fpr_bonafide_asv_tau90\endcsname{0.131}
\expandafter\def\csname cvn@g2.pd.aasist_l_la19.P3.fpr_bonafide_asv_tau90\endcsname{51}
\expandafter\def\csname cvd@g2.pd.aasist_l_la19.P3.fpr_bonafide_asv_tau90\endcsname{390}
\expandafter\def\csname cv@g2.pd.aasist_l_la19.P3.fpr_librispeech_tau50\endcsname{0.05}
\expandafter\def\csname cvn@g2.pd.aasist_l_la19.P3.fpr_librispeech_tau50\endcsname{15}
\expandafter\def\csname cvd@g2.pd.aasist_l_la19.P3.fpr_librispeech_tau50\endcsname{300}
\expandafter\def\csname cv@g2.pd.aasist_l_la19.P3.fpr_librispeech_tau90\endcsname{0.557}
\expandafter\def\csname cvn@g2.pd.aasist_l_la19.P3.fpr_librispeech_tau90\endcsname{167}
\expandafter\def\csname cvd@g2.pd.aasist_l_la19.P3.fpr_librispeech_tau90\endcsname{300}
\expandafter\def\csname cv@g2.pd.aasist_l_la19.P4a+A.det_cb_default_tau50\endcsname{0.303}
\expandafter\def\csname cvn@g2.pd.aasist_l_la19.P4a+A.det_cb_default_tau50\endcsname{91}
\expandafter\def\csname cvd@g2.pd.aasist_l_la19.P4a+A.det_cb_default_tau50\endcsname{300}
\expandafter\def\csname cv@g2.pd.aasist_l_la19.P4a+A.det_cb_default_tau90\endcsname{0.93}
\expandafter\def\csname cvn@g2.pd.aasist_l_la19.P4a+A.det_cb_default_tau90\endcsname{279}
\expandafter\def\csname cvd@g2.pd.aasist_l_la19.P4a+A.det_cb_default_tau90\endcsname{300}
\expandafter\def\csname cv@g2.pd.aasist_l_la19.P4a+A.det_cb_pre_tau50\endcsname{0.233}
\expandafter\def\csname cvn@g2.pd.aasist_l_la19.P4a+A.det_cb_pre_tau50\endcsname{70}
\expandafter\def\csname cvd@g2.pd.aasist_l_la19.P4a+A.det_cb_pre_tau50\endcsname{300}
\expandafter\def\csname cv@g2.pd.aasist_l_la19.P4a+A.det_cb_pre_tau90\endcsname{0.897}
\expandafter\def\csname cvn@g2.pd.aasist_l_la19.P4a+A.det_cb_pre_tau90\endcsname{269}
\expandafter\def\csname cvd@g2.pd.aasist_l_la19.P4a+A.det_cb_pre_tau90\endcsname{300}
\expandafter\def\csname cv@g2.pd.aasist_l_la19.P4a+A.det_spoof_asv_tau50\endcsname{0.608}
\expandafter\def\csname cvn@g2.pd.aasist_l_la19.P4a+A.det_spoof_asv_tau50\endcsname{237}
\expandafter\def\csname cvd@g2.pd.aasist_l_la19.P4a+A.det_spoof_asv_tau50\endcsname{390}
\expandafter\def\csname cv@g2.pd.aasist_l_la19.P4a+A.det_spoof_asv_tau90\endcsname{0.977}
\expandafter\def\csname cvn@g2.pd.aasist_l_la19.P4a+A.det_spoof_asv_tau90\endcsname{381}
\expandafter\def\csname cvd@g2.pd.aasist_l_la19.P4a+A.det_spoof_asv_tau90\endcsname{390}
\expandafter\def\csname cv@g2.pd.aasist_l_la19.P4a+A.eer_lib_vs_cb_default\endcsname{40.3\%}
\expandafter\def\csname cvd@g2.pd.aasist_l_la19.P4a+A.eer_lib_vs_cb_default\endcsname{300+300}
\expandafter\def\csname cv@g2.pd.aasist_l_la19.P4a+A.eer_test\endcsname{10.5\%}
\expandafter\def\csname cvd@g2.pd.aasist_l_la19.P4a+A.eer_test\endcsname{390+390}
\expandafter\def\csname cv@g2.pd.aasist_l_la19.P4a+A.fpr_bonafide_asv_tau50\endcsname{0.0103}
\expandafter\def\csname cvn@g2.pd.aasist_l_la19.P4a+A.fpr_bonafide_asv_tau50\endcsname{4}
\expandafter\def\csname cvd@g2.pd.aasist_l_la19.P4a+A.fpr_bonafide_asv_tau50\endcsname{390}
\expandafter\def\csname cv@g2.pd.aasist_l_la19.P4a+A.fpr_bonafide_asv_tau90\endcsname{0.377}
\expandafter\def\csname cvn@g2.pd.aasist_l_la19.P4a+A.fpr_bonafide_asv_tau90\endcsname{147}
\expandafter\def\csname cvd@g2.pd.aasist_l_la19.P4a+A.fpr_bonafide_asv_tau90\endcsname{390}
\expandafter\def\csname cv@g2.pd.aasist_l_la19.P4a+A.fpr_librispeech_tau50\endcsname{0.16}
\expandafter\def\csname cvn@g2.pd.aasist_l_la19.P4a+A.fpr_librispeech_tau50\endcsname{48}
\expandafter\def\csname cvd@g2.pd.aasist_l_la19.P4a+A.fpr_librispeech_tau50\endcsname{300}
\expandafter\def\csname cv@g2.pd.aasist_l_la19.P4a+A.fpr_librispeech_tau90\endcsname{0.86}
\expandafter\def\csname cvn@g2.pd.aasist_l_la19.P4a+A.fpr_librispeech_tau90\endcsname{258}
\expandafter\def\csname cvd@g2.pd.aasist_l_la19.P4a+A.fpr_librispeech_tau90\endcsname{300}
\expandafter\def\csname cv@g2.pd.aasist_l_la19.P4a.det_cb_default_tau50\endcsname{0.207}
\expandafter\def\csname cvn@g2.pd.aasist_l_la19.P4a.det_cb_default_tau50\endcsname{62}
\expandafter\def\csname cvd@g2.pd.aasist_l_la19.P4a.det_cb_default_tau50\endcsname{300}
\expandafter\def\csname cv@g2.pd.aasist_l_la19.P4a.det_cb_default_tau90\endcsname{0.877}
\expandafter\def\csname cvn@g2.pd.aasist_l_la19.P4a.det_cb_default_tau90\endcsname{263}
\expandafter\def\csname cvd@g2.pd.aasist_l_la19.P4a.det_cb_default_tau90\endcsname{300}
\expandafter\def\csname cv@g2.pd.aasist_l_la19.P4a.det_cb_pre_tau50\endcsname{0.157}
\expandafter\def\csname cvn@g2.pd.aasist_l_la19.P4a.det_cb_pre_tau50\endcsname{47}
\expandafter\def\csname cvd@g2.pd.aasist_l_la19.P4a.det_cb_pre_tau50\endcsname{300}
\expandafter\def\csname cv@g2.pd.aasist_l_la19.P4a.det_cb_pre_tau90\endcsname{0.817}
\expandafter\def\csname cvn@g2.pd.aasist_l_la19.P4a.det_cb_pre_tau90\endcsname{245}
\expandafter\def\csname cvd@g2.pd.aasist_l_la19.P4a.det_cb_pre_tau90\endcsname{300}
\expandafter\def\csname cv@g2.pd.aasist_l_la19.P4a.det_spoof_asv_tau50\endcsname{0.587}
\expandafter\def\csname cvn@g2.pd.aasist_l_la19.P4a.det_spoof_asv_tau50\endcsname{229}
\expandafter\def\csname cvd@g2.pd.aasist_l_la19.P4a.det_spoof_asv_tau50\endcsname{390}
\expandafter\def\csname cv@g2.pd.aasist_l_la19.P4a.det_spoof_asv_tau90\endcsname{0.967}
\expandafter\def\csname cvn@g2.pd.aasist_l_la19.P4a.det_spoof_asv_tau90\endcsname{377}
\expandafter\def\csname cvd@g2.pd.aasist_l_la19.P4a.det_spoof_asv_tau90\endcsname{390}
\expandafter\def\csname cv@g2.pd.aasist_l_la19.P4a.eer_lib_vs_cb_default\endcsname{42.3\%}
\expandafter\def\csname cvd@g2.pd.aasist_l_la19.P4a.eer_lib_vs_cb_default\endcsname{300+300}
\expandafter\def\csname cv@g2.pd.aasist_l_la19.P4a.eer_test\endcsname{9.7\%}
\expandafter\def\csname cvd@g2.pd.aasist_l_la19.P4a.eer_test\endcsname{390+390}
\expandafter\def\csname cv@g2.pd.aasist_l_la19.P4a.fpr_bonafide_asv_tau50\endcsname{0.0077}
\expandafter\def\csname cvn@g2.pd.aasist_l_la19.P4a.fpr_bonafide_asv_tau50\endcsname{3}
\expandafter\def\csname cvd@g2.pd.aasist_l_la19.P4a.fpr_bonafide_asv_tau50\endcsname{390}
\expandafter\def\csname cv@g2.pd.aasist_l_la19.P4a.fpr_bonafide_asv_tau90\endcsname{0.282}
\expandafter\def\csname cvn@g2.pd.aasist_l_la19.P4a.fpr_bonafide_asv_tau90\endcsname{110}
\expandafter\def\csname cvd@g2.pd.aasist_l_la19.P4a.fpr_bonafide_asv_tau90\endcsname{390}
\expandafter\def\csname cv@g2.pd.aasist_l_la19.P4a.fpr_librispeech_tau50\endcsname{0.0967}
\expandafter\def\csname cvn@g2.pd.aasist_l_la19.P4a.fpr_librispeech_tau50\endcsname{29}
\expandafter\def\csname cvd@g2.pd.aasist_l_la19.P4a.fpr_librispeech_tau50\endcsname{300}
\expandafter\def\csname cv@g2.pd.aasist_l_la19.P4a.fpr_librispeech_tau90\endcsname{0.75}
\expandafter\def\csname cvn@g2.pd.aasist_l_la19.P4a.fpr_librispeech_tau90\endcsname{225}
\expandafter\def\csname cvd@g2.pd.aasist_l_la19.P4a.fpr_librispeech_tau90\endcsname{300}
\expandafter\def\csname cv@g2.pd.aasist_l_la19.clean.det_cb_default_tau50\endcsname{0.01}
\expandafter\def\csname cvn@g2.pd.aasist_l_la19.clean.det_cb_default_tau50\endcsname{3}
\expandafter\def\csname cvd@g2.pd.aasist_l_la19.clean.det_cb_default_tau50\endcsname{300}
\expandafter\def\csname cv@g2.pd.aasist_l_la19.clean.det_cb_default_tau90\endcsname{0.257}
\expandafter\def\csname cvn@g2.pd.aasist_l_la19.clean.det_cb_default_tau90\endcsname{77}
\expandafter\def\csname cvd@g2.pd.aasist_l_la19.clean.det_cb_default_tau90\endcsname{300}
\expandafter\def\csname cv@g2.pd.aasist_l_la19.clean.det_cb_pre_tau50\endcsname{0.01}
\expandafter\def\csname cvn@g2.pd.aasist_l_la19.clean.det_cb_pre_tau50\endcsname{3}
\expandafter\def\csname cvd@g2.pd.aasist_l_la19.clean.det_cb_pre_tau50\endcsname{300}
\expandafter\def\csname cv@g2.pd.aasist_l_la19.clean.det_cb_pre_tau90\endcsname{0.223}
\expandafter\def\csname cvn@g2.pd.aasist_l_la19.clean.det_cb_pre_tau90\endcsname{67}
\expandafter\def\csname cvd@g2.pd.aasist_l_la19.clean.det_cb_pre_tau90\endcsname{300}
\expandafter\def\csname cv@g2.pd.aasist_l_la19.clean.det_spoof_asv_tau50\endcsname{0.482}
\expandafter\def\csname cvn@g2.pd.aasist_l_la19.clean.det_spoof_asv_tau50\endcsname{188}
\expandafter\def\csname cvd@g2.pd.aasist_l_la19.clean.det_spoof_asv_tau50\endcsname{390}
\expandafter\def\csname cv@g2.pd.aasist_l_la19.clean.det_spoof_asv_tau90\endcsname{0.913}
\expandafter\def\csname cvn@g2.pd.aasist_l_la19.clean.det_spoof_asv_tau90\endcsname{356}
\expandafter\def\csname cvd@g2.pd.aasist_l_la19.clean.det_spoof_asv_tau90\endcsname{390}
\expandafter\def\csname cv@g2.pd.aasist_l_la19.clean.eer_lib_vs_cb_default\endcsname{43.3\%}
\expandafter\def\csname cvd@g2.pd.aasist_l_la19.clean.eer_lib_vs_cb_default\endcsname{300+300}
\expandafter\def\csname cv@g2.pd.aasist_l_la19.clean.eer_test\endcsname{1.0\%}
\expandafter\def\csname cvd@g2.pd.aasist_l_la19.clean.eer_test\endcsname{390+390}
\expandafter\def\csname cv@g2.pd.aasist_l_la19.clean.fpr_bonafide_asv_tau50\endcsname{0}
\expandafter\def\csname cvn@g2.pd.aasist_l_la19.clean.fpr_bonafide_asv_tau50\endcsname{0}
\expandafter\def\csname cvd@g2.pd.aasist_l_la19.clean.fpr_bonafide_asv_tau50\endcsname{390}
\expandafter\def\csname cv@g2.pd.aasist_l_la19.clean.fpr_bonafide_asv_tau90\endcsname{0}
\expandafter\def\csname cvn@g2.pd.aasist_l_la19.clean.fpr_bonafide_asv_tau90\endcsname{0}
\expandafter\def\csname cvd@g2.pd.aasist_l_la19.clean.fpr_bonafide_asv_tau90\endcsname{390}
\expandafter\def\csname cv@g2.pd.aasist_l_la19.clean.fpr_librispeech_tau50\endcsname{0}
\expandafter\def\csname cvn@g2.pd.aasist_l_la19.clean.fpr_librispeech_tau50\endcsname{0}
\expandafter\def\csname cvd@g2.pd.aasist_l_la19.clean.fpr_librispeech_tau50\endcsname{300}
\expandafter\def\csname cv@g2.pd.aasist_l_la19.clean.fpr_librispeech_tau90\endcsname{0.183}
\expandafter\def\csname cvn@g2.pd.aasist_l_la19.clean.fpr_librispeech_tau90\endcsname{55}
\expandafter\def\csname cvd@g2.pd.aasist_l_la19.clean.fpr_librispeech_tau90\endcsname{300}
\expandafter\def\csname cv@g2.pd.aasist_l_la19.eer_clean_full\endcsname{0.9\%}
\expandafter\def\csname cvd@g2.pd.aasist_l_la19.eer_clean_full\endcsname{1560+1560}
\expandafter\def\csname cv@g2.pd.aasist_l_la19.eer_clean_test_eval\endcsname{1.0\%}
\expandafter\def\csname cvd@g2.pd.aasist_l_la19.eer_clean_test_eval\endcsname{390+390}
\expandafter\def\csname cv@g2.pd.aasist_la19.C0.det_cb_default_tau50\endcsname{0.01}
\expandafter\def\csname cvn@g2.pd.aasist_la19.C0.det_cb_default_tau50\endcsname{3}
\expandafter\def\csname cvd@g2.pd.aasist_la19.C0.det_cb_default_tau50\endcsname{300}
\expandafter\def\csname cv@g2.pd.aasist_la19.C0.det_cb_default_tau90\endcsname{0.21}
\expandafter\def\csname cvn@g2.pd.aasist_la19.C0.det_cb_default_tau90\endcsname{63}
\expandafter\def\csname cvd@g2.pd.aasist_la19.C0.det_cb_default_tau90\endcsname{300}
\expandafter\def\csname cv@g2.pd.aasist_la19.C0.det_cb_pre_tau50\endcsname{0}
\expandafter\def\csname cvn@g2.pd.aasist_la19.C0.det_cb_pre_tau50\endcsname{0}
\expandafter\def\csname cvd@g2.pd.aasist_la19.C0.det_cb_pre_tau50\endcsname{300}
\expandafter\def\csname cv@g2.pd.aasist_la19.C0.det_cb_pre_tau90\endcsname{0.19}
\expandafter\def\csname cvn@g2.pd.aasist_la19.C0.det_cb_pre_tau90\endcsname{57}
\expandafter\def\csname cvd@g2.pd.aasist_la19.C0.det_cb_pre_tau90\endcsname{300}
\expandafter\def\csname cv@g2.pd.aasist_la19.C0.det_spoof_asv_tau50\endcsname{0.251}
\expandafter\def\csname cvn@g2.pd.aasist_la19.C0.det_spoof_asv_tau50\endcsname{98}
\expandafter\def\csname cvd@g2.pd.aasist_la19.C0.det_spoof_asv_tau50\endcsname{390}
\expandafter\def\csname cv@g2.pd.aasist_la19.C0.det_spoof_asv_tau90\endcsname{0.795}
\expandafter\def\csname cvn@g2.pd.aasist_la19.C0.det_spoof_asv_tau90\endcsname{310}
\expandafter\def\csname cvd@g2.pd.aasist_la19.C0.det_spoof_asv_tau90\endcsname{390}
\expandafter\def\csname cv@g2.pd.aasist_la19.C0.eer_lib_vs_cb_default\endcsname{43.3\%}
\expandafter\def\csname cvd@g2.pd.aasist_la19.C0.eer_lib_vs_cb_default\endcsname{300+300}
\expandafter\def\csname cv@g2.pd.aasist_la19.C0.eer_test\endcsname{4.6\%}
\expandafter\def\csname cvd@g2.pd.aasist_la19.C0.eer_test\endcsname{390+390}
\expandafter\def\csname cv@g2.pd.aasist_la19.C0.fpr_bonafide_asv_tau50\endcsname{0}
\expandafter\def\csname cvn@g2.pd.aasist_la19.C0.fpr_bonafide_asv_tau50\endcsname{0}
\expandafter\def\csname cvd@g2.pd.aasist_la19.C0.fpr_bonafide_asv_tau50\endcsname{390}
\expandafter\def\csname cv@g2.pd.aasist_la19.C0.fpr_bonafide_asv_tau90\endcsname{0.0026}
\expandafter\def\csname cvn@g2.pd.aasist_la19.C0.fpr_bonafide_asv_tau90\endcsname{1}
\expandafter\def\csname cvd@g2.pd.aasist_la19.C0.fpr_bonafide_asv_tau90\endcsname{390}
\expandafter\def\csname cv@g2.pd.aasist_la19.C0.fpr_librispeech_tau50\endcsname{0.01}
\expandafter\def\csname cvn@g2.pd.aasist_la19.C0.fpr_librispeech_tau50\endcsname{3}
\expandafter\def\csname cvd@g2.pd.aasist_la19.C0.fpr_librispeech_tau50\endcsname{300}
\expandafter\def\csname cv@g2.pd.aasist_la19.C0.fpr_librispeech_tau90\endcsname{0.117}
\expandafter\def\csname cvn@g2.pd.aasist_la19.C0.fpr_librispeech_tau90\endcsname{35}
\expandafter\def\csname cvd@g2.pd.aasist_la19.C0.fpr_librispeech_tau90\endcsname{300}
\expandafter\def\csname cv@g2.pd.aasist_la19.C1b.det_cb_default_tau50\endcsname{0.04}
\expandafter\def\csname cvn@g2.pd.aasist_la19.C1b.det_cb_default_tau50\endcsname{12}
\expandafter\def\csname cvd@g2.pd.aasist_la19.C1b.det_cb_default_tau50\endcsname{300}
\expandafter\def\csname cv@g2.pd.aasist_la19.C1b.det_cb_default_tau90\endcsname{0.367}
\expandafter\def\csname cvn@g2.pd.aasist_la19.C1b.det_cb_default_tau90\endcsname{110}
\expandafter\def\csname cvd@g2.pd.aasist_la19.C1b.det_cb_default_tau90\endcsname{300}
\expandafter\def\csname cv@g2.pd.aasist_la19.C1b.det_cb_pre_tau50\endcsname{0.0233}
\expandafter\def\csname cvn@g2.pd.aasist_la19.C1b.det_cb_pre_tau50\endcsname{7}
\expandafter\def\csname cvd@g2.pd.aasist_la19.C1b.det_cb_pre_tau50\endcsname{300}
\expandafter\def\csname cv@g2.pd.aasist_la19.C1b.det_cb_pre_tau90\endcsname{0.313}
\expandafter\def\csname cvn@g2.pd.aasist_la19.C1b.det_cb_pre_tau90\endcsname{94}
\expandafter\def\csname cvd@g2.pd.aasist_la19.C1b.det_cb_pre_tau90\endcsname{300}
\expandafter\def\csname cv@g2.pd.aasist_la19.C1b.det_spoof_asv_tau50\endcsname{0.331}
\expandafter\def\csname cvn@g2.pd.aasist_la19.C1b.det_spoof_asv_tau50\endcsname{129}
\expandafter\def\csname cvd@g2.pd.aasist_la19.C1b.det_spoof_asv_tau50\endcsname{390}
\expandafter\def\csname cv@g2.pd.aasist_la19.C1b.det_spoof_asv_tau90\endcsname{0.885}
\expandafter\def\csname cvn@g2.pd.aasist_la19.C1b.det_spoof_asv_tau90\endcsname{345}
\expandafter\def\csname cvd@g2.pd.aasist_la19.C1b.det_spoof_asv_tau90\endcsname{390}
\expandafter\def\csname cv@g2.pd.aasist_la19.C1b.eer_lib_vs_cb_default\endcsname{43.7\%}
\expandafter\def\csname cvd@g2.pd.aasist_la19.C1b.eer_lib_vs_cb_default\endcsname{300+300}
\expandafter\def\csname cv@g2.pd.aasist_la19.C1b.eer_test\endcsname{5.4\%}
\expandafter\def\csname cvd@g2.pd.aasist_la19.C1b.eer_test\endcsname{390+390}
\expandafter\def\csname cv@g2.pd.aasist_la19.C1b.fpr_bonafide_asv_tau50\endcsname{0}
\expandafter\def\csname cvn@g2.pd.aasist_la19.C1b.fpr_bonafide_asv_tau50\endcsname{0}
\expandafter\def\csname cvd@g2.pd.aasist_la19.C1b.fpr_bonafide_asv_tau50\endcsname{390}
\expandafter\def\csname cv@g2.pd.aasist_la19.C1b.fpr_bonafide_asv_tau90\endcsname{0.0154}
\expandafter\def\csname cvn@g2.pd.aasist_la19.C1b.fpr_bonafide_asv_tau90\endcsname{6}
\expandafter\def\csname cvd@g2.pd.aasist_la19.C1b.fpr_bonafide_asv_tau90\endcsname{390}
\expandafter\def\csname cv@g2.pd.aasist_la19.C1b.fpr_librispeech_tau50\endcsname{0.0133}
\expandafter\def\csname cvn@g2.pd.aasist_la19.C1b.fpr_librispeech_tau50\endcsname{4}
\expandafter\def\csname cvd@g2.pd.aasist_la19.C1b.fpr_librispeech_tau50\endcsname{300}
\expandafter\def\csname cv@g2.pd.aasist_la19.C1b.fpr_librispeech_tau90\endcsname{0.22}
\expandafter\def\csname cvn@g2.pd.aasist_la19.C1b.fpr_librispeech_tau90\endcsname{66}
\expandafter\def\csname cvd@g2.pd.aasist_la19.C1b.fpr_librispeech_tau90\endcsname{300}
\expandafter\def\csname cv@g2.pd.aasist_la19.P1+A.det_cb_default_tau50\endcsname{0.0533}
\expandafter\def\csname cvn@g2.pd.aasist_la19.P1+A.det_cb_default_tau50\endcsname{16}
\expandafter\def\csname cvd@g2.pd.aasist_la19.P1+A.det_cb_default_tau50\endcsname{300}
\expandafter\def\csname cv@g2.pd.aasist_la19.P1+A.det_cb_default_tau90\endcsname{0.383}
\expandafter\def\csname cvn@g2.pd.aasist_la19.P1+A.det_cb_default_tau90\endcsname{115}
\expandafter\def\csname cvd@g2.pd.aasist_la19.P1+A.det_cb_default_tau90\endcsname{300}
\expandafter\def\csname cv@g2.pd.aasist_la19.P1+A.det_cb_pre_tau50\endcsname{0.0533}
\expandafter\def\csname cvn@g2.pd.aasist_la19.P1+A.det_cb_pre_tau50\endcsname{16}
\expandafter\def\csname cvd@g2.pd.aasist_la19.P1+A.det_cb_pre_tau50\endcsname{300}
\expandafter\def\csname cv@g2.pd.aasist_la19.P1+A.det_cb_pre_tau90\endcsname{0.337}
\expandafter\def\csname cvn@g2.pd.aasist_la19.P1+A.det_cb_pre_tau90\endcsname{101}
\expandafter\def\csname cvd@g2.pd.aasist_la19.P1+A.det_cb_pre_tau90\endcsname{300}
\expandafter\def\csname cv@g2.pd.aasist_la19.P1+A.det_spoof_asv_tau50\endcsname{0.387}
\expandafter\def\csname cvn@g2.pd.aasist_la19.P1+A.det_spoof_asv_tau50\endcsname{151}
\expandafter\def\csname cvd@g2.pd.aasist_la19.P1+A.det_spoof_asv_tau50\endcsname{390}
\expandafter\def\csname cv@g2.pd.aasist_la19.P1+A.det_spoof_asv_tau90\endcsname{0.879}
\expandafter\def\csname cvn@g2.pd.aasist_la19.P1+A.det_spoof_asv_tau90\endcsname{343}
\expandafter\def\csname cvd@g2.pd.aasist_la19.P1+A.det_spoof_asv_tau90\endcsname{390}
\expandafter\def\csname cv@g2.pd.aasist_la19.P1+A.eer_lib_vs_cb_default\endcsname{42.7\%}
\expandafter\def\csname cvd@g2.pd.aasist_la19.P1+A.eer_lib_vs_cb_default\endcsname{300+300}
\expandafter\def\csname cv@g2.pd.aasist_la19.P1+A.eer_test\endcsname{7.7\%}
\expandafter\def\csname cvd@g2.pd.aasist_la19.P1+A.eer_test\endcsname{390+390}
\expandafter\def\csname cv@g2.pd.aasist_la19.P1+A.fpr_bonafide_asv_tau50\endcsname{0}
\expandafter\def\csname cvn@g2.pd.aasist_la19.P1+A.fpr_bonafide_asv_tau50\endcsname{0}
\expandafter\def\csname cvd@g2.pd.aasist_la19.P1+A.fpr_bonafide_asv_tau50\endcsname{390}
\expandafter\def\csname cv@g2.pd.aasist_la19.P1+A.fpr_bonafide_asv_tau90\endcsname{0.0256}
\expandafter\def\csname cvn@g2.pd.aasist_la19.P1+A.fpr_bonafide_asv_tau90\endcsname{10}
\expandafter\def\csname cvd@g2.pd.aasist_la19.P1+A.fpr_bonafide_asv_tau90\endcsname{390}
\expandafter\def\csname cv@g2.pd.aasist_la19.P1+A.fpr_librispeech_tau50\endcsname{0.0233}
\expandafter\def\csname cvn@g2.pd.aasist_la19.P1+A.fpr_librispeech_tau50\endcsname{7}
\expandafter\def\csname cvd@g2.pd.aasist_la19.P1+A.fpr_librispeech_tau50\endcsname{300}
\expandafter\def\csname cv@g2.pd.aasist_la19.P1+A.fpr_librispeech_tau90\endcsname{0.263}
\expandafter\def\csname cvn@g2.pd.aasist_la19.P1+A.fpr_librispeech_tau90\endcsname{79}
\expandafter\def\csname cvd@g2.pd.aasist_la19.P1+A.fpr_librispeech_tau90\endcsname{300}
\expandafter\def\csname cv@g2.pd.aasist_la19.P1.det_cb_default_tau50\endcsname{0.03}
\expandafter\def\csname cvn@g2.pd.aasist_la19.P1.det_cb_default_tau50\endcsname{9}
\expandafter\def\csname cvd@g2.pd.aasist_la19.P1.det_cb_default_tau50\endcsname{300}
\expandafter\def\csname cv@g2.pd.aasist_la19.P1.det_cb_default_tau90\endcsname{0.307}
\expandafter\def\csname cvn@g2.pd.aasist_la19.P1.det_cb_default_tau90\endcsname{92}
\expandafter\def\csname cvd@g2.pd.aasist_la19.P1.det_cb_default_tau90\endcsname{300}
\expandafter\def\csname cv@g2.pd.aasist_la19.P1.det_cb_pre_tau50\endcsname{0.0133}
\expandafter\def\csname cvn@g2.pd.aasist_la19.P1.det_cb_pre_tau50\endcsname{4}
\expandafter\def\csname cvd@g2.pd.aasist_la19.P1.det_cb_pre_tau50\endcsname{300}
\expandafter\def\csname cv@g2.pd.aasist_la19.P1.det_cb_pre_tau90\endcsname{0.277}
\expandafter\def\csname cvn@g2.pd.aasist_la19.P1.det_cb_pre_tau90\endcsname{83}
\expandafter\def\csname cvd@g2.pd.aasist_la19.P1.det_cb_pre_tau90\endcsname{300}
\expandafter\def\csname cv@g2.pd.aasist_la19.P1.det_spoof_asv_tau50\endcsname{0.305}
\expandafter\def\csname cvn@g2.pd.aasist_la19.P1.det_spoof_asv_tau50\endcsname{119}
\expandafter\def\csname cvd@g2.pd.aasist_la19.P1.det_spoof_asv_tau50\endcsname{390}
\expandafter\def\csname cv@g2.pd.aasist_la19.P1.det_spoof_asv_tau90\endcsname{0.867}
\expandafter\def\csname cvn@g2.pd.aasist_la19.P1.det_spoof_asv_tau90\endcsname{338}
\expandafter\def\csname cvd@g2.pd.aasist_la19.P1.det_spoof_asv_tau90\endcsname{390}
\expandafter\def\csname cv@g2.pd.aasist_la19.P1.eer_lib_vs_cb_default\endcsname{43.0\%}
\expandafter\def\csname cvd@g2.pd.aasist_la19.P1.eer_lib_vs_cb_default\endcsname{300+300}
\expandafter\def\csname cv@g2.pd.aasist_la19.P1.eer_test\endcsname{6.2\%}
\expandafter\def\csname cvd@g2.pd.aasist_la19.P1.eer_test\endcsname{390+390}
\expandafter\def\csname cv@g2.pd.aasist_la19.P1.fpr_bonafide_asv_tau50\endcsname{0}
\expandafter\def\csname cvn@g2.pd.aasist_la19.P1.fpr_bonafide_asv_tau50\endcsname{0}
\expandafter\def\csname cvd@g2.pd.aasist_la19.P1.fpr_bonafide_asv_tau50\endcsname{390}
\expandafter\def\csname cv@g2.pd.aasist_la19.P1.fpr_bonafide_asv_tau90\endcsname{0.0282}
\expandafter\def\csname cvn@g2.pd.aasist_la19.P1.fpr_bonafide_asv_tau90\endcsname{11}
\expandafter\def\csname cvd@g2.pd.aasist_la19.P1.fpr_bonafide_asv_tau90\endcsname{390}
\expandafter\def\csname cv@g2.pd.aasist_la19.P1.fpr_librispeech_tau50\endcsname{0.01}
\expandafter\def\csname cvn@g2.pd.aasist_la19.P1.fpr_librispeech_tau50\endcsname{3}
\expandafter\def\csname cvd@g2.pd.aasist_la19.P1.fpr_librispeech_tau50\endcsname{300}
\expandafter\def\csname cv@g2.pd.aasist_la19.P1.fpr_librispeech_tau90\endcsname{0.177}
\expandafter\def\csname cvn@g2.pd.aasist_la19.P1.fpr_librispeech_tau90\endcsname{53}
\expandafter\def\csname cvd@g2.pd.aasist_la19.P1.fpr_librispeech_tau90\endcsname{300}
\expandafter\def\csname cv@g2.pd.aasist_la19.P2+A.det_cb_default_tau50\endcsname{0.0567}
\expandafter\def\csname cvn@g2.pd.aasist_la19.P2+A.det_cb_default_tau50\endcsname{17}
\expandafter\def\csname cvd@g2.pd.aasist_la19.P2+A.det_cb_default_tau50\endcsname{300}
\expandafter\def\csname cv@g2.pd.aasist_la19.P2+A.det_cb_default_tau90\endcsname{0.387}
\expandafter\def\csname cvn@g2.pd.aasist_la19.P2+A.det_cb_default_tau90\endcsname{116}
\expandafter\def\csname cvd@g2.pd.aasist_la19.P2+A.det_cb_default_tau90\endcsname{300}
\expandafter\def\csname cv@g2.pd.aasist_la19.P2+A.det_cb_pre_tau50\endcsname{0.04}
\expandafter\def\csname cvn@g2.pd.aasist_la19.P2+A.det_cb_pre_tau50\endcsname{12}
\expandafter\def\csname cvd@g2.pd.aasist_la19.P2+A.det_cb_pre_tau50\endcsname{300}
\expandafter\def\csname cv@g2.pd.aasist_la19.P2+A.det_cb_pre_tau90\endcsname{0.38}
\expandafter\def\csname cvn@g2.pd.aasist_la19.P2+A.det_cb_pre_tau90\endcsname{114}
\expandafter\def\csname cvd@g2.pd.aasist_la19.P2+A.det_cb_pre_tau90\endcsname{300}
\expandafter\def\csname cv@g2.pd.aasist_la19.P2+A.det_spoof_asv_tau50\endcsname{0.39}
\expandafter\def\csname cvn@g2.pd.aasist_la19.P2+A.det_spoof_asv_tau50\endcsname{152}
\expandafter\def\csname cvd@g2.pd.aasist_la19.P2+A.det_spoof_asv_tau50\endcsname{390}
\expandafter\def\csname cv@g2.pd.aasist_la19.P2+A.det_spoof_asv_tau90\endcsname{0.839}
\expandafter\def\csname cvn@g2.pd.aasist_la19.P2+A.det_spoof_asv_tau90\endcsname{327}
\expandafter\def\csname cvd@g2.pd.aasist_la19.P2+A.det_spoof_asv_tau90\endcsname{390}
\expandafter\def\csname cv@g2.pd.aasist_la19.P2+A.eer_lib_vs_cb_default\endcsname{41.7\%}
\expandafter\def\csname cvd@g2.pd.aasist_la19.P2+A.eer_lib_vs_cb_default\endcsname{300+300}
\expandafter\def\csname cv@g2.pd.aasist_la19.P2+A.eer_test\endcsname{9.0\%}
\expandafter\def\csname cvd@g2.pd.aasist_la19.P2+A.eer_test\endcsname{390+390}
\expandafter\def\csname cv@g2.pd.aasist_la19.P2+A.fpr_bonafide_asv_tau50\endcsname{0}
\expandafter\def\csname cvn@g2.pd.aasist_la19.P2+A.fpr_bonafide_asv_tau50\endcsname{0}
\expandafter\def\csname cvd@g2.pd.aasist_la19.P2+A.fpr_bonafide_asv_tau50\endcsname{390}
\expandafter\def\csname cv@g2.pd.aasist_la19.P2+A.fpr_bonafide_asv_tau90\endcsname{0.0359}
\expandafter\def\csname cvn@g2.pd.aasist_la19.P2+A.fpr_bonafide_asv_tau90\endcsname{14}
\expandafter\def\csname cvd@g2.pd.aasist_la19.P2+A.fpr_bonafide_asv_tau90\endcsname{390}
\expandafter\def\csname cv@g2.pd.aasist_la19.P2+A.fpr_librispeech_tau50\endcsname{0.0167}
\expandafter\def\csname cvn@g2.pd.aasist_la19.P2+A.fpr_librispeech_tau50\endcsname{5}
\expandafter\def\csname cvd@g2.pd.aasist_la19.P2+A.fpr_librispeech_tau50\endcsname{300}
\expandafter\def\csname cv@g2.pd.aasist_la19.P2+A.fpr_librispeech_tau90\endcsname{0.233}
\expandafter\def\csname cvn@g2.pd.aasist_la19.P2+A.fpr_librispeech_tau90\endcsname{70}
\expandafter\def\csname cvd@g2.pd.aasist_la19.P2+A.fpr_librispeech_tau90\endcsname{300}
\expandafter\def\csname cv@g2.pd.aasist_la19.P2.det_cb_default_tau50\endcsname{0.0233}
\expandafter\def\csname cvn@g2.pd.aasist_la19.P2.det_cb_default_tau50\endcsname{7}
\expandafter\def\csname cvd@g2.pd.aasist_la19.P2.det_cb_default_tau50\endcsname{300}
\expandafter\def\csname cv@g2.pd.aasist_la19.P2.det_cb_default_tau90\endcsname{0.267}
\expandafter\def\csname cvn@g2.pd.aasist_la19.P2.det_cb_default_tau90\endcsname{80}
\expandafter\def\csname cvd@g2.pd.aasist_la19.P2.det_cb_default_tau90\endcsname{300}
\expandafter\def\csname cv@g2.pd.aasist_la19.P2.det_cb_pre_tau50\endcsname{0.0133}
\expandafter\def\csname cvn@g2.pd.aasist_la19.P2.det_cb_pre_tau50\endcsname{4}
\expandafter\def\csname cvd@g2.pd.aasist_la19.P2.det_cb_pre_tau50\endcsname{300}
\expandafter\def\csname cv@g2.pd.aasist_la19.P2.det_cb_pre_tau90\endcsname{0.243}
\expandafter\def\csname cvn@g2.pd.aasist_la19.P2.det_cb_pre_tau90\endcsname{73}
\expandafter\def\csname cvd@g2.pd.aasist_la19.P2.det_cb_pre_tau90\endcsname{300}
\expandafter\def\csname cv@g2.pd.aasist_la19.P2.det_spoof_asv_tau50\endcsname{0.308}
\expandafter\def\csname cvn@g2.pd.aasist_la19.P2.det_spoof_asv_tau50\endcsname{120}
\expandafter\def\csname cvd@g2.pd.aasist_la19.P2.det_spoof_asv_tau50\endcsname{390}
\expandafter\def\csname cv@g2.pd.aasist_la19.P2.det_spoof_asv_tau90\endcsname{0.839}
\expandafter\def\csname cvn@g2.pd.aasist_la19.P2.det_spoof_asv_tau90\endcsname{327}
\expandafter\def\csname cvd@g2.pd.aasist_la19.P2.det_spoof_asv_tau90\endcsname{390}
\expandafter\def\csname cv@g2.pd.aasist_la19.P2.eer_lib_vs_cb_default\endcsname{43.0\%}
\expandafter\def\csname cvd@g2.pd.aasist_la19.P2.eer_lib_vs_cb_default\endcsname{300+300}
\expandafter\def\csname cv@g2.pd.aasist_la19.P2.eer_test\endcsname{8.5\%}
\expandafter\def\csname cvd@g2.pd.aasist_la19.P2.eer_test\endcsname{390+390}
\expandafter\def\csname cv@g2.pd.aasist_la19.P2.fpr_bonafide_asv_tau50\endcsname{0}
\expandafter\def\csname cvn@g2.pd.aasist_la19.P2.fpr_bonafide_asv_tau50\endcsname{0}
\expandafter\def\csname cvd@g2.pd.aasist_la19.P2.fpr_bonafide_asv_tau50\endcsname{390}
\expandafter\def\csname cv@g2.pd.aasist_la19.P2.fpr_bonafide_asv_tau90\endcsname{0.0333}
\expandafter\def\csname cvn@g2.pd.aasist_la19.P2.fpr_bonafide_asv_tau90\endcsname{13}
\expandafter\def\csname cvd@g2.pd.aasist_la19.P2.fpr_bonafide_asv_tau90\endcsname{390}
\expandafter\def\csname cv@g2.pd.aasist_la19.P2.fpr_librispeech_tau50\endcsname{0.0067}
\expandafter\def\csname cvn@g2.pd.aasist_la19.P2.fpr_librispeech_tau50\endcsname{2}
\expandafter\def\csname cvd@g2.pd.aasist_la19.P2.fpr_librispeech_tau50\endcsname{300}
\expandafter\def\csname cv@g2.pd.aasist_la19.P2.fpr_librispeech_tau90\endcsname{0.163}
\expandafter\def\csname cvn@g2.pd.aasist_la19.P2.fpr_librispeech_tau90\endcsname{49}
\expandafter\def\csname cvd@g2.pd.aasist_la19.P2.fpr_librispeech_tau90\endcsname{300}
\expandafter\def\csname cv@g2.pd.aasist_la19.P3+A.det_cb_default_tau50\endcsname{0.157}
\expandafter\def\csname cvn@g2.pd.aasist_la19.P3+A.det_cb_default_tau50\endcsname{47}
\expandafter\def\csname cvd@g2.pd.aasist_la19.P3+A.det_cb_default_tau50\endcsname{300}
\expandafter\def\csname cv@g2.pd.aasist_la19.P3+A.det_cb_default_tau90\endcsname{0.72}
\expandafter\def\csname cvn@g2.pd.aasist_la19.P3+A.det_cb_default_tau90\endcsname{216}
\expandafter\def\csname cvd@g2.pd.aasist_la19.P3+A.det_cb_default_tau90\endcsname{300}
\expandafter\def\csname cv@g2.pd.aasist_la19.P3+A.det_cb_pre_tau50\endcsname{0.137}
\expandafter\def\csname cvn@g2.pd.aasist_la19.P3+A.det_cb_pre_tau50\endcsname{41}
\expandafter\def\csname cvd@g2.pd.aasist_la19.P3+A.det_cb_pre_tau50\endcsname{300}
\expandafter\def\csname cv@g2.pd.aasist_la19.P3+A.det_cb_pre_tau90\endcsname{0.657}
\expandafter\def\csname cvn@g2.pd.aasist_la19.P3+A.det_cb_pre_tau90\endcsname{197}
\expandafter\def\csname cvd@g2.pd.aasist_la19.P3+A.det_cb_pre_tau90\endcsname{300}
\expandafter\def\csname cv@g2.pd.aasist_la19.P3+A.det_spoof_asv_tau50\endcsname{0.51}
\expandafter\def\csname cvn@g2.pd.aasist_la19.P3+A.det_spoof_asv_tau50\endcsname{199}
\expandafter\def\csname cvd@g2.pd.aasist_la19.P3+A.det_spoof_asv_tau50\endcsname{390}
\expandafter\def\csname cv@g2.pd.aasist_la19.P3+A.det_spoof_asv_tau90\endcsname{0.939}
\expandafter\def\csname cvn@g2.pd.aasist_la19.P3+A.det_spoof_asv_tau90\endcsname{366}
\expandafter\def\csname cvd@g2.pd.aasist_la19.P3+A.det_spoof_asv_tau90\endcsname{390}
\expandafter\def\csname cv@g2.pd.aasist_la19.P3+A.eer_lib_vs_cb_default\endcsname{42.0\%}
\expandafter\def\csname cvd@g2.pd.aasist_la19.P3+A.eer_lib_vs_cb_default\endcsname{300+300}
\expandafter\def\csname cv@g2.pd.aasist_la19.P3+A.eer_test\endcsname{8.5\%}
\expandafter\def\csname cvd@g2.pd.aasist_la19.P3+A.eer_test\endcsname{390+390}
\expandafter\def\csname cv@g2.pd.aasist_la19.P3+A.fpr_bonafide_asv_tau50\endcsname{0}
\expandafter\def\csname cvn@g2.pd.aasist_la19.P3+A.fpr_bonafide_asv_tau50\endcsname{0}
\expandafter\def\csname cvd@g2.pd.aasist_la19.P3+A.fpr_bonafide_asv_tau50\endcsname{390}
\expandafter\def\csname cv@g2.pd.aasist_la19.P3+A.fpr_bonafide_asv_tau90\endcsname{0.136}
\expandafter\def\csname cvn@g2.pd.aasist_la19.P3+A.fpr_bonafide_asv_tau90\endcsname{53}
\expandafter\def\csname cvd@g2.pd.aasist_la19.P3+A.fpr_bonafide_asv_tau90\endcsname{390}
\expandafter\def\csname cv@g2.pd.aasist_la19.P3+A.fpr_librispeech_tau50\endcsname{0.1}
\expandafter\def\csname cvn@g2.pd.aasist_la19.P3+A.fpr_librispeech_tau50\endcsname{30}
\expandafter\def\csname cvd@g2.pd.aasist_la19.P3+A.fpr_librispeech_tau50\endcsname{300}
\expandafter\def\csname cv@g2.pd.aasist_la19.P3+A.fpr_librispeech_tau90\endcsname{0.583}
\expandafter\def\csname cvn@g2.pd.aasist_la19.P3+A.fpr_librispeech_tau90\endcsname{175}
\expandafter\def\csname cvd@g2.pd.aasist_la19.P3+A.fpr_librispeech_tau90\endcsname{300}
\expandafter\def\csname cv@g2.pd.aasist_la19.P3.det_cb_default_tau50\endcsname{0.0967}
\expandafter\def\csname cvn@g2.pd.aasist_la19.P3.det_cb_default_tau50\endcsname{29}
\expandafter\def\csname cvd@g2.pd.aasist_la19.P3.det_cb_default_tau50\endcsname{300}
\expandafter\def\csname cv@g2.pd.aasist_la19.P3.det_cb_default_tau90\endcsname{0.553}
\expandafter\def\csname cvn@g2.pd.aasist_la19.P3.det_cb_default_tau90\endcsname{166}
\expandafter\def\csname cvd@g2.pd.aasist_la19.P3.det_cb_default_tau90\endcsname{300}
\expandafter\def\csname cv@g2.pd.aasist_la19.P3.det_cb_pre_tau50\endcsname{0.0767}
\expandafter\def\csname cvn@g2.pd.aasist_la19.P3.det_cb_pre_tau50\endcsname{23}
\expandafter\def\csname cvd@g2.pd.aasist_la19.P3.det_cb_pre_tau50\endcsname{300}
\expandafter\def\csname cv@g2.pd.aasist_la19.P3.det_cb_pre_tau90\endcsname{0.477}
\expandafter\def\csname cvn@g2.pd.aasist_la19.P3.det_cb_pre_tau90\endcsname{143}
\expandafter\def\csname cvd@g2.pd.aasist_la19.P3.det_cb_pre_tau90\endcsname{300}
\expandafter\def\csname cv@g2.pd.aasist_la19.P3.det_spoof_asv_tau50\endcsname{0.426}
\expandafter\def\csname cvn@g2.pd.aasist_la19.P3.det_spoof_asv_tau50\endcsname{166}
\expandafter\def\csname cvd@g2.pd.aasist_la19.P3.det_spoof_asv_tau50\endcsname{390}
\expandafter\def\csname cv@g2.pd.aasist_la19.P3.det_spoof_asv_tau90\endcsname{0.933}
\expandafter\def\csname cvn@g2.pd.aasist_la19.P3.det_spoof_asv_tau90\endcsname{364}
\expandafter\def\csname cvd@g2.pd.aasist_la19.P3.det_spoof_asv_tau90\endcsname{390}
\expandafter\def\csname cv@g2.pd.aasist_la19.P3.eer_lib_vs_cb_default\endcsname{44.0\%}
\expandafter\def\csname cvd@g2.pd.aasist_la19.P3.eer_lib_vs_cb_default\endcsname{300+300}
\expandafter\def\csname cv@g2.pd.aasist_la19.P3.eer_test\endcsname{7.9\%}
\expandafter\def\csname cvd@g2.pd.aasist_la19.P3.eer_test\endcsname{390+390}
\expandafter\def\csname cv@g2.pd.aasist_la19.P3.fpr_bonafide_asv_tau50\endcsname{0}
\expandafter\def\csname cvn@g2.pd.aasist_la19.P3.fpr_bonafide_asv_tau50\endcsname{0}
\expandafter\def\csname cvd@g2.pd.aasist_la19.P3.fpr_bonafide_asv_tau50\endcsname{390}
\expandafter\def\csname cv@g2.pd.aasist_la19.P3.fpr_bonafide_asv_tau90\endcsname{0.0974}
\expandafter\def\csname cvn@g2.pd.aasist_la19.P3.fpr_bonafide_asv_tau90\endcsname{38}
\expandafter\def\csname cvd@g2.pd.aasist_la19.P3.fpr_bonafide_asv_tau90\endcsname{390}
\expandafter\def\csname cv@g2.pd.aasist_la19.P3.fpr_librispeech_tau50\endcsname{0.0467}
\expandafter\def\csname cvn@g2.pd.aasist_la19.P3.fpr_librispeech_tau50\endcsname{14}
\expandafter\def\csname cvd@g2.pd.aasist_la19.P3.fpr_librispeech_tau50\endcsname{300}
\expandafter\def\csname cv@g2.pd.aasist_la19.P3.fpr_librispeech_tau90\endcsname{0.437}
\expandafter\def\csname cvn@g2.pd.aasist_la19.P3.fpr_librispeech_tau90\endcsname{131}
\expandafter\def\csname cvd@g2.pd.aasist_la19.P3.fpr_librispeech_tau90\endcsname{300}
\expandafter\def\csname cv@g2.pd.aasist_la19.P4a+A.det_cb_default_tau50\endcsname{0.253}
\expandafter\def\csname cvn@g2.pd.aasist_la19.P4a+A.det_cb_default_tau50\endcsname{76}
\expandafter\def\csname cvd@g2.pd.aasist_la19.P4a+A.det_cb_default_tau50\endcsname{300}
\expandafter\def\csname cv@g2.pd.aasist_la19.P4a+A.det_cb_default_tau90\endcsname{0.837}
\expandafter\def\csname cvn@g2.pd.aasist_la19.P4a+A.det_cb_default_tau90\endcsname{251}
\expandafter\def\csname cvd@g2.pd.aasist_la19.P4a+A.det_cb_default_tau90\endcsname{300}
\expandafter\def\csname cv@g2.pd.aasist_la19.P4a+A.det_cb_pre_tau50\endcsname{0.187}
\expandafter\def\csname cvn@g2.pd.aasist_la19.P4a+A.det_cb_pre_tau50\endcsname{56}
\expandafter\def\csname cvd@g2.pd.aasist_la19.P4a+A.det_cb_pre_tau50\endcsname{300}
\expandafter\def\csname cv@g2.pd.aasist_la19.P4a+A.det_cb_pre_tau90\endcsname{0.79}
\expandafter\def\csname cvn@g2.pd.aasist_la19.P4a+A.det_cb_pre_tau90\endcsname{237}
\expandafter\def\csname cvd@g2.pd.aasist_la19.P4a+A.det_cb_pre_tau90\endcsname{300}
\expandafter\def\csname cv@g2.pd.aasist_la19.P4a+A.det_spoof_asv_tau50\endcsname{0.59}
\expandafter\def\csname cvn@g2.pd.aasist_la19.P4a+A.det_spoof_asv_tau50\endcsname{230}
\expandafter\def\csname cvd@g2.pd.aasist_la19.P4a+A.det_spoof_asv_tau50\endcsname{390}
\expandafter\def\csname cv@g2.pd.aasist_la19.P4a+A.det_spoof_asv_tau90\endcsname{0.972}
\expandafter\def\csname cvn@g2.pd.aasist_la19.P4a+A.det_spoof_asv_tau90\endcsname{379}
\expandafter\def\csname cvd@g2.pd.aasist_la19.P4a+A.det_spoof_asv_tau90\endcsname{390}
\expandafter\def\csname cv@g2.pd.aasist_la19.P4a+A.eer_lib_vs_cb_default\endcsname{42.3\%}
\expandafter\def\csname cvd@g2.pd.aasist_la19.P4a+A.eer_lib_vs_cb_default\endcsname{300+300}
\expandafter\def\csname cv@g2.pd.aasist_la19.P4a+A.eer_test\endcsname{11.0\%}
\expandafter\def\csname cvd@g2.pd.aasist_la19.P4a+A.eer_test\endcsname{390+390}
\expandafter\def\csname cv@g2.pd.aasist_la19.P4a+A.fpr_bonafide_asv_tau50\endcsname{0}
\expandafter\def\csname cvn@g2.pd.aasist_la19.P4a+A.fpr_bonafide_asv_tau50\endcsname{0}
\expandafter\def\csname cvd@g2.pd.aasist_la19.P4a+A.fpr_bonafide_asv_tau50\endcsname{390}
\expandafter\def\csname cv@g2.pd.aasist_la19.P4a+A.fpr_bonafide_asv_tau90\endcsname{0.282}
\expandafter\def\csname cvn@g2.pd.aasist_la19.P4a+A.fpr_bonafide_asv_tau90\endcsname{110}
\expandafter\def\csname cvd@g2.pd.aasist_la19.P4a+A.fpr_bonafide_asv_tau90\endcsname{390}
\expandafter\def\csname cv@g2.pd.aasist_la19.P4a+A.fpr_librispeech_tau50\endcsname{0.18}
\expandafter\def\csname cvn@g2.pd.aasist_la19.P4a+A.fpr_librispeech_tau50\endcsname{54}
\expandafter\def\csname cvd@g2.pd.aasist_la19.P4a+A.fpr_librispeech_tau50\endcsname{300}
\expandafter\def\csname cv@g2.pd.aasist_la19.P4a+A.fpr_librispeech_tau90\endcsname{0.727}
\expandafter\def\csname cvn@g2.pd.aasist_la19.P4a+A.fpr_librispeech_tau90\endcsname{218}
\expandafter\def\csname cvd@g2.pd.aasist_la19.P4a+A.fpr_librispeech_tau90\endcsname{300}
\expandafter\def\csname cv@g2.pd.aasist_la19.P4a.det_cb_default_tau50\endcsname{0.15}
\expandafter\def\csname cvn@g2.pd.aasist_la19.P4a.det_cb_default_tau50\endcsname{45}
\expandafter\def\csname cvd@g2.pd.aasist_la19.P4a.det_cb_default_tau50\endcsname{300}
\expandafter\def\csname cv@g2.pd.aasist_la19.P4a.det_cb_default_tau90\endcsname{0.74}
\expandafter\def\csname cvn@g2.pd.aasist_la19.P4a.det_cb_default_tau90\endcsname{222}
\expandafter\def\csname cvd@g2.pd.aasist_la19.P4a.det_cb_default_tau90\endcsname{300}
\expandafter\def\csname cv@g2.pd.aasist_la19.P4a.det_cb_pre_tau50\endcsname{0.123}
\expandafter\def\csname cvn@g2.pd.aasist_la19.P4a.det_cb_pre_tau50\endcsname{37}
\expandafter\def\csname cvd@g2.pd.aasist_la19.P4a.det_cb_pre_tau50\endcsname{300}
\expandafter\def\csname cv@g2.pd.aasist_la19.P4a.det_cb_pre_tau90\endcsname{0.643}
\expandafter\def\csname cvn@g2.pd.aasist_la19.P4a.det_cb_pre_tau90\endcsname{193}
\expandafter\def\csname cvd@g2.pd.aasist_la19.P4a.det_cb_pre_tau90\endcsname{300}
\expandafter\def\csname cv@g2.pd.aasist_la19.P4a.det_spoof_asv_tau50\endcsname{0.505}
\expandafter\def\csname cvn@g2.pd.aasist_la19.P4a.det_spoof_asv_tau50\endcsname{197}
\expandafter\def\csname cvd@g2.pd.aasist_la19.P4a.det_spoof_asv_tau50\endcsname{390}
\expandafter\def\csname cv@g2.pd.aasist_la19.P4a.det_spoof_asv_tau90\endcsname{0.964}
\expandafter\def\csname cvn@g2.pd.aasist_la19.P4a.det_spoof_asv_tau90\endcsname{376}
\expandafter\def\csname cvd@g2.pd.aasist_la19.P4a.det_spoof_asv_tau90\endcsname{390}
\expandafter\def\csname cv@g2.pd.aasist_la19.P4a.eer_lib_vs_cb_default\endcsname{43.7\%}
\expandafter\def\csname cvd@g2.pd.aasist_la19.P4a.eer_lib_vs_cb_default\endcsname{300+300}
\expandafter\def\csname cv@g2.pd.aasist_la19.P4a.eer_test\endcsname{9.0\%}
\expandafter\def\csname cvd@g2.pd.aasist_la19.P4a.eer_test\endcsname{390+390}
\expandafter\def\csname cv@g2.pd.aasist_la19.P4a.fpr_bonafide_asv_tau50\endcsname{0.0026}
\expandafter\def\csname cvn@g2.pd.aasist_la19.P4a.fpr_bonafide_asv_tau50\endcsname{1}
\expandafter\def\csname cvd@g2.pd.aasist_la19.P4a.fpr_bonafide_asv_tau50\endcsname{390}
\expandafter\def\csname cv@g2.pd.aasist_la19.P4a.fpr_bonafide_asv_tau90\endcsname{0.251}
\expandafter\def\csname cvn@g2.pd.aasist_la19.P4a.fpr_bonafide_asv_tau90\endcsname{98}
\expandafter\def\csname cvd@g2.pd.aasist_la19.P4a.fpr_bonafide_asv_tau90\endcsname{390}
\expandafter\def\csname cv@g2.pd.aasist_la19.P4a.fpr_librispeech_tau50\endcsname{0.1}
\expandafter\def\csname cvn@g2.pd.aasist_la19.P4a.fpr_librispeech_tau50\endcsname{30}
\expandafter\def\csname cvd@g2.pd.aasist_la19.P4a.fpr_librispeech_tau50\endcsname{300}
\expandafter\def\csname cv@g2.pd.aasist_la19.P4a.fpr_librispeech_tau90\endcsname{0.603}
\expandafter\def\csname cvn@g2.pd.aasist_la19.P4a.fpr_librispeech_tau90\endcsname{181}
\expandafter\def\csname cvd@g2.pd.aasist_la19.P4a.fpr_librispeech_tau90\endcsname{300}
\expandafter\def\csname cv@g2.pd.aasist_la19.clean.det_cb_default_tau50\endcsname{0.01}
\expandafter\def\csname cvn@g2.pd.aasist_la19.clean.det_cb_default_tau50\endcsname{3}
\expandafter\def\csname cvd@g2.pd.aasist_la19.clean.det_cb_default_tau50\endcsname{300}
\expandafter\def\csname cv@g2.pd.aasist_la19.clean.det_cb_default_tau90\endcsname{0.21}
\expandafter\def\csname cvn@g2.pd.aasist_la19.clean.det_cb_default_tau90\endcsname{63}
\expandafter\def\csname cvd@g2.pd.aasist_la19.clean.det_cb_default_tau90\endcsname{300}
\expandafter\def\csname cv@g2.pd.aasist_la19.clean.det_cb_pre_tau50\endcsname{0}
\expandafter\def\csname cvn@g2.pd.aasist_la19.clean.det_cb_pre_tau50\endcsname{0}
\expandafter\def\csname cvd@g2.pd.aasist_la19.clean.det_cb_pre_tau50\endcsname{300}
\expandafter\def\csname cv@g2.pd.aasist_la19.clean.det_cb_pre_tau90\endcsname{0.19}
\expandafter\def\csname cvn@g2.pd.aasist_la19.clean.det_cb_pre_tau90\endcsname{57}
\expandafter\def\csname cvd@g2.pd.aasist_la19.clean.det_cb_pre_tau90\endcsname{300}
\expandafter\def\csname cv@g2.pd.aasist_la19.clean.det_spoof_asv_tau50\endcsname{0.462}
\expandafter\def\csname cvn@g2.pd.aasist_la19.clean.det_spoof_asv_tau50\endcsname{180}
\expandafter\def\csname cvd@g2.pd.aasist_la19.clean.det_spoof_asv_tau50\endcsname{390}
\expandafter\def\csname cv@g2.pd.aasist_la19.clean.det_spoof_asv_tau90\endcsname{0.89}
\expandafter\def\csname cvn@g2.pd.aasist_la19.clean.det_spoof_asv_tau90\endcsname{347}
\expandafter\def\csname cvd@g2.pd.aasist_la19.clean.det_spoof_asv_tau90\endcsname{390}
\expandafter\def\csname cv@g2.pd.aasist_la19.clean.eer_lib_vs_cb_default\endcsname{43.3\%}
\expandafter\def\csname cvd@g2.pd.aasist_la19.clean.eer_lib_vs_cb_default\endcsname{300+300}
\expandafter\def\csname cv@g2.pd.aasist_la19.clean.eer_test\endcsname{1.3\%}
\expandafter\def\csname cvd@g2.pd.aasist_la19.clean.eer_test\endcsname{390+390}
\expandafter\def\csname cv@g2.pd.aasist_la19.clean.fpr_bonafide_asv_tau50\endcsname{0}
\expandafter\def\csname cvn@g2.pd.aasist_la19.clean.fpr_bonafide_asv_tau50\endcsname{0}
\expandafter\def\csname cvd@g2.pd.aasist_la19.clean.fpr_bonafide_asv_tau50\endcsname{390}
\expandafter\def\csname cv@g2.pd.aasist_la19.clean.fpr_bonafide_asv_tau90\endcsname{0}
\expandafter\def\csname cvn@g2.pd.aasist_la19.clean.fpr_bonafide_asv_tau90\endcsname{0}
\expandafter\def\csname cvd@g2.pd.aasist_la19.clean.fpr_bonafide_asv_tau90\endcsname{390}
\expandafter\def\csname cv@g2.pd.aasist_la19.clean.fpr_librispeech_tau50\endcsname{0.01}
\expandafter\def\csname cvn@g2.pd.aasist_la19.clean.fpr_librispeech_tau50\endcsname{3}
\expandafter\def\csname cvd@g2.pd.aasist_la19.clean.fpr_librispeech_tau50\endcsname{300}
\expandafter\def\csname cv@g2.pd.aasist_la19.clean.fpr_librispeech_tau90\endcsname{0.117}
\expandafter\def\csname cvn@g2.pd.aasist_la19.clean.fpr_librispeech_tau90\endcsname{35}
\expandafter\def\csname cvd@g2.pd.aasist_la19.clean.fpr_librispeech_tau90\endcsname{300}
\expandafter\def\csname cv@g2.pd.aasist_la19.eer_clean_full\endcsname{1.0\%}
\expandafter\def\csname cvd@g2.pd.aasist_la19.eer_clean_full\endcsname{1560+1560}
\expandafter\def\csname cv@g2.pd.aasist_la19.eer_clean_test_eval\endcsname{1.3\%}
\expandafter\def\csname cvd@g2.pd.aasist_la19.eer_clean_test_eval\endcsname{390+390}
\expandafter\def\csname cv@g2.pd.rawgat_st.C0.det_cb_default_tau50\endcsname{0}
\expandafter\def\csname cvn@g2.pd.rawgat_st.C0.det_cb_default_tau50\endcsname{0}
\expandafter\def\csname cvd@g2.pd.rawgat_st.C0.det_cb_default_tau50\endcsname{300}
\expandafter\def\csname cv@g2.pd.rawgat_st.C0.det_cb_default_tau90\endcsname{0.127}
\expandafter\def\csname cvn@g2.pd.rawgat_st.C0.det_cb_default_tau90\endcsname{38}
\expandafter\def\csname cvd@g2.pd.rawgat_st.C0.det_cb_default_tau90\endcsname{300}
\expandafter\def\csname cv@g2.pd.rawgat_st.C0.det_cb_pre_tau50\endcsname{0}
\expandafter\def\csname cvn@g2.pd.rawgat_st.C0.det_cb_pre_tau50\endcsname{0}
\expandafter\def\csname cvd@g2.pd.rawgat_st.C0.det_cb_pre_tau50\endcsname{300}
\expandafter\def\csname cv@g2.pd.rawgat_st.C0.det_cb_pre_tau90\endcsname{0.123}
\expandafter\def\csname cvn@g2.pd.rawgat_st.C0.det_cb_pre_tau90\endcsname{37}
\expandafter\def\csname cvd@g2.pd.rawgat_st.C0.det_cb_pre_tau90\endcsname{300}
\expandafter\def\csname cv@g2.pd.rawgat_st.C0.det_spoof_asv_tau50\endcsname{0.149}
\expandafter\def\csname cvn@g2.pd.rawgat_st.C0.det_spoof_asv_tau50\endcsname{58}
\expandafter\def\csname cvd@g2.pd.rawgat_st.C0.det_spoof_asv_tau50\endcsname{390}
\expandafter\def\csname cv@g2.pd.rawgat_st.C0.det_spoof_asv_tau90\endcsname{0.556}
\expandafter\def\csname cvn@g2.pd.rawgat_st.C0.det_spoof_asv_tau90\endcsname{217}
\expandafter\def\csname cvd@g2.pd.rawgat_st.C0.det_spoof_asv_tau90\endcsname{390}
\expandafter\def\csname cv@g2.pd.rawgat_st.C0.eer_lib_vs_cb_default\endcsname{41.7\%}
\expandafter\def\csname cvd@g2.pd.rawgat_st.C0.eer_lib_vs_cb_default\endcsname{300+300}
\expandafter\def\csname cv@g2.pd.rawgat_st.C0.eer_test\endcsname{2.8\%}
\expandafter\def\csname cvd@g2.pd.rawgat_st.C0.eer_test\endcsname{390+390}
\expandafter\def\csname cv@g2.pd.rawgat_st.C0.fpr_bonafide_asv_tau50\endcsname{0}
\expandafter\def\csname cvn@g2.pd.rawgat_st.C0.fpr_bonafide_asv_tau50\endcsname{0}
\expandafter\def\csname cvd@g2.pd.rawgat_st.C0.fpr_bonafide_asv_tau50\endcsname{390}
\expandafter\def\csname cv@g2.pd.rawgat_st.C0.fpr_bonafide_asv_tau90\endcsname{0.0026}
\expandafter\def\csname cvn@g2.pd.rawgat_st.C0.fpr_bonafide_asv_tau90\endcsname{1}
\expandafter\def\csname cvd@g2.pd.rawgat_st.C0.fpr_bonafide_asv_tau90\endcsname{390}
\expandafter\def\csname cv@g2.pd.rawgat_st.C0.fpr_librispeech_tau50\endcsname{0.0033}
\expandafter\def\csname cvn@g2.pd.rawgat_st.C0.fpr_librispeech_tau50\endcsname{1}
\expandafter\def\csname cvd@g2.pd.rawgat_st.C0.fpr_librispeech_tau50\endcsname{300}
\expandafter\def\csname cv@g2.pd.rawgat_st.C0.fpr_librispeech_tau90\endcsname{0.06}
\expandafter\def\csname cvn@g2.pd.rawgat_st.C0.fpr_librispeech_tau90\endcsname{18}
\expandafter\def\csname cvd@g2.pd.rawgat_st.C0.fpr_librispeech_tau90\endcsname{300}
\expandafter\def\csname cv@g2.pd.rawgat_st.C1b.det_cb_default_tau50\endcsname{0.0033}
\expandafter\def\csname cvn@g2.pd.rawgat_st.C1b.det_cb_default_tau50\endcsname{1}
\expandafter\def\csname cvd@g2.pd.rawgat_st.C1b.det_cb_default_tau50\endcsname{300}
\expandafter\def\csname cv@g2.pd.rawgat_st.C1b.det_cb_default_tau90\endcsname{0.2}
\expandafter\def\csname cvn@g2.pd.rawgat_st.C1b.det_cb_default_tau90\endcsname{60}
\expandafter\def\csname cvd@g2.pd.rawgat_st.C1b.det_cb_default_tau90\endcsname{300}
\expandafter\def\csname cv@g2.pd.rawgat_st.C1b.det_cb_pre_tau50\endcsname{0.0033}
\expandafter\def\csname cvn@g2.pd.rawgat_st.C1b.det_cb_pre_tau50\endcsname{1}
\expandafter\def\csname cvd@g2.pd.rawgat_st.C1b.det_cb_pre_tau50\endcsname{300}
\expandafter\def\csname cv@g2.pd.rawgat_st.C1b.det_cb_pre_tau90\endcsname{0.183}
\expandafter\def\csname cvn@g2.pd.rawgat_st.C1b.det_cb_pre_tau90\endcsname{55}
\expandafter\def\csname cvd@g2.pd.rawgat_st.C1b.det_cb_pre_tau90\endcsname{300}
\expandafter\def\csname cv@g2.pd.rawgat_st.C1b.det_spoof_asv_tau50\endcsname{0.159}
\expandafter\def\csname cvn@g2.pd.rawgat_st.C1b.det_spoof_asv_tau50\endcsname{62}
\expandafter\def\csname cvd@g2.pd.rawgat_st.C1b.det_spoof_asv_tau50\endcsname{390}
\expandafter\def\csname cv@g2.pd.rawgat_st.C1b.det_spoof_asv_tau90\endcsname{0.641}
\expandafter\def\csname cvn@g2.pd.rawgat_st.C1b.det_spoof_asv_tau90\endcsname{250}
\expandafter\def\csname cvd@g2.pd.rawgat_st.C1b.det_spoof_asv_tau90\endcsname{390}
\expandafter\def\csname cv@g2.pd.rawgat_st.C1b.eer_lib_vs_cb_default\endcsname{43.3\%}
\expandafter\def\csname cvd@g2.pd.rawgat_st.C1b.eer_lib_vs_cb_default\endcsname{300+300}
\expandafter\def\csname cv@g2.pd.rawgat_st.C1b.eer_test\endcsname{3.6\%}
\expandafter\def\csname cvd@g2.pd.rawgat_st.C1b.eer_test\endcsname{390+390}
\expandafter\def\csname cv@g2.pd.rawgat_st.C1b.fpr_bonafide_asv_tau50\endcsname{0}
\expandafter\def\csname cvn@g2.pd.rawgat_st.C1b.fpr_bonafide_asv_tau50\endcsname{0}
\expandafter\def\csname cvd@g2.pd.rawgat_st.C1b.fpr_bonafide_asv_tau50\endcsname{390}
\expandafter\def\csname cv@g2.pd.rawgat_st.C1b.fpr_bonafide_asv_tau90\endcsname{0.0026}
\expandafter\def\csname cvn@g2.pd.rawgat_st.C1b.fpr_bonafide_asv_tau90\endcsname{1}
\expandafter\def\csname cvd@g2.pd.rawgat_st.C1b.fpr_bonafide_asv_tau90\endcsname{390}
\expandafter\def\csname cv@g2.pd.rawgat_st.C1b.fpr_librispeech_tau50\endcsname{0.0133}
\expandafter\def\csname cvn@g2.pd.rawgat_st.C1b.fpr_librispeech_tau50\endcsname{4}
\expandafter\def\csname cvd@g2.pd.rawgat_st.C1b.fpr_librispeech_tau50\endcsname{300}
\expandafter\def\csname cv@g2.pd.rawgat_st.C1b.fpr_librispeech_tau90\endcsname{0.09}
\expandafter\def\csname cvn@g2.pd.rawgat_st.C1b.fpr_librispeech_tau90\endcsname{27}
\expandafter\def\csname cvd@g2.pd.rawgat_st.C1b.fpr_librispeech_tau90\endcsname{300}
\expandafter\def\csname cv@g2.pd.rawgat_st.P1+A.det_cb_default_tau50\endcsname{0.0167}
\expandafter\def\csname cvn@g2.pd.rawgat_st.P1+A.det_cb_default_tau50\endcsname{5}
\expandafter\def\csname cvd@g2.pd.rawgat_st.P1+A.det_cb_default_tau50\endcsname{300}
\expandafter\def\csname cv@g2.pd.rawgat_st.P1+A.det_cb_default_tau90\endcsname{0.233}
\expandafter\def\csname cvn@g2.pd.rawgat_st.P1+A.det_cb_default_tau90\endcsname{70}
\expandafter\def\csname cvd@g2.pd.rawgat_st.P1+A.det_cb_default_tau90\endcsname{300}
\expandafter\def\csname cv@g2.pd.rawgat_st.P1+A.det_cb_pre_tau50\endcsname{0.0133}
\expandafter\def\csname cvn@g2.pd.rawgat_st.P1+A.det_cb_pre_tau50\endcsname{4}
\expandafter\def\csname cvd@g2.pd.rawgat_st.P1+A.det_cb_pre_tau50\endcsname{300}
\expandafter\def\csname cv@g2.pd.rawgat_st.P1+A.det_cb_pre_tau90\endcsname{0.213}
\expandafter\def\csname cvn@g2.pd.rawgat_st.P1+A.det_cb_pre_tau90\endcsname{64}
\expandafter\def\csname cvd@g2.pd.rawgat_st.P1+A.det_cb_pre_tau90\endcsname{300}
\expandafter\def\csname cv@g2.pd.rawgat_st.P1+A.det_spoof_asv_tau50\endcsname{0.185}
\expandafter\def\csname cvn@g2.pd.rawgat_st.P1+A.det_spoof_asv_tau50\endcsname{72}
\expandafter\def\csname cvd@g2.pd.rawgat_st.P1+A.det_spoof_asv_tau50\endcsname{390}
\expandafter\def\csname cv@g2.pd.rawgat_st.P1+A.det_spoof_asv_tau90\endcsname{0.656}
\expandafter\def\csname cvn@g2.pd.rawgat_st.P1+A.det_spoof_asv_tau90\endcsname{256}
\expandafter\def\csname cvd@g2.pd.rawgat_st.P1+A.det_spoof_asv_tau90\endcsname{390}
\expandafter\def\csname cv@g2.pd.rawgat_st.P1+A.eer_lib_vs_cb_default\endcsname{42.0\%}
\expandafter\def\csname cvd@g2.pd.rawgat_st.P1+A.eer_lib_vs_cb_default\endcsname{300+300}
\expandafter\def\csname cv@g2.pd.rawgat_st.P1+A.eer_test\endcsname{5.6\%}
\expandafter\def\csname cvd@g2.pd.rawgat_st.P1+A.eer_test\endcsname{390+390}
\expandafter\def\csname cv@g2.pd.rawgat_st.P1+A.fpr_bonafide_asv_tau50\endcsname{0}
\expandafter\def\csname cvn@g2.pd.rawgat_st.P1+A.fpr_bonafide_asv_tau50\endcsname{0}
\expandafter\def\csname cvd@g2.pd.rawgat_st.P1+A.fpr_bonafide_asv_tau50\endcsname{390}
\expandafter\def\csname cv@g2.pd.rawgat_st.P1+A.fpr_bonafide_asv_tau90\endcsname{0.0051}
\expandafter\def\csname cvn@g2.pd.rawgat_st.P1+A.fpr_bonafide_asv_tau90\endcsname{2}
\expandafter\def\csname cvd@g2.pd.rawgat_st.P1+A.fpr_bonafide_asv_tau90\endcsname{390}
\expandafter\def\csname cv@g2.pd.rawgat_st.P1+A.fpr_librispeech_tau50\endcsname{0.0067}
\expandafter\def\csname cvn@g2.pd.rawgat_st.P1+A.fpr_librispeech_tau50\endcsname{2}
\expandafter\def\csname cvd@g2.pd.rawgat_st.P1+A.fpr_librispeech_tau50\endcsname{300}
\expandafter\def\csname cv@g2.pd.rawgat_st.P1+A.fpr_librispeech_tau90\endcsname{0.123}
\expandafter\def\csname cvn@g2.pd.rawgat_st.P1+A.fpr_librispeech_tau90\endcsname{37}
\expandafter\def\csname cvd@g2.pd.rawgat_st.P1+A.fpr_librispeech_tau90\endcsname{300}
\expandafter\def\csname cv@g2.pd.rawgat_st.P1.det_cb_default_tau50\endcsname{0.0033}
\expandafter\def\csname cvn@g2.pd.rawgat_st.P1.det_cb_default_tau50\endcsname{1}
\expandafter\def\csname cvd@g2.pd.rawgat_st.P1.det_cb_default_tau50\endcsname{300}
\expandafter\def\csname cv@g2.pd.rawgat_st.P1.det_cb_default_tau90\endcsname{0.177}
\expandafter\def\csname cvn@g2.pd.rawgat_st.P1.det_cb_default_tau90\endcsname{53}
\expandafter\def\csname cvd@g2.pd.rawgat_st.P1.det_cb_default_tau90\endcsname{300}
\expandafter\def\csname cv@g2.pd.rawgat_st.P1.det_cb_pre_tau50\endcsname{0}
\expandafter\def\csname cvn@g2.pd.rawgat_st.P1.det_cb_pre_tau50\endcsname{0}
\expandafter\def\csname cvd@g2.pd.rawgat_st.P1.det_cb_pre_tau50\endcsname{300}
\expandafter\def\csname cv@g2.pd.rawgat_st.P1.det_cb_pre_tau90\endcsname{0.14}
\expandafter\def\csname cvn@g2.pd.rawgat_st.P1.det_cb_pre_tau90\endcsname{42}
\expandafter\def\csname cvd@g2.pd.rawgat_st.P1.det_cb_pre_tau90\endcsname{300}
\expandafter\def\csname cv@g2.pd.rawgat_st.P1.det_spoof_asv_tau50\endcsname{0.187}
\expandafter\def\csname cvn@g2.pd.rawgat_st.P1.det_spoof_asv_tau50\endcsname{73}
\expandafter\def\csname cvd@g2.pd.rawgat_st.P1.det_spoof_asv_tau50\endcsname{390}
\expandafter\def\csname cv@g2.pd.rawgat_st.P1.det_spoof_asv_tau90\endcsname{0.664}
\expandafter\def\csname cvn@g2.pd.rawgat_st.P1.det_spoof_asv_tau90\endcsname{259}
\expandafter\def\csname cvd@g2.pd.rawgat_st.P1.det_spoof_asv_tau90\endcsname{390}
\expandafter\def\csname cv@g2.pd.rawgat_st.P1.eer_lib_vs_cb_default\endcsname{40.3\%}
\expandafter\def\csname cvd@g2.pd.rawgat_st.P1.eer_lib_vs_cb_default\endcsname{300+300}
\expandafter\def\csname cv@g2.pd.rawgat_st.P1.eer_test\endcsname{4.1\%}
\expandafter\def\csname cvd@g2.pd.rawgat_st.P1.eer_test\endcsname{390+390}
\expandafter\def\csname cv@g2.pd.rawgat_st.P1.fpr_bonafide_asv_tau50\endcsname{0}
\expandafter\def\csname cvn@g2.pd.rawgat_st.P1.fpr_bonafide_asv_tau50\endcsname{0}
\expandafter\def\csname cvd@g2.pd.rawgat_st.P1.fpr_bonafide_asv_tau50\endcsname{390}
\expandafter\def\csname cv@g2.pd.rawgat_st.P1.fpr_bonafide_asv_tau90\endcsname{0.0026}
\expandafter\def\csname cvn@g2.pd.rawgat_st.P1.fpr_bonafide_asv_tau90\endcsname{1}
\expandafter\def\csname cvd@g2.pd.rawgat_st.P1.fpr_bonafide_asv_tau90\endcsname{390}
\expandafter\def\csname cv@g2.pd.rawgat_st.P1.fpr_librispeech_tau50\endcsname{0.0133}
\expandafter\def\csname cvn@g2.pd.rawgat_st.P1.fpr_librispeech_tau50\endcsname{4}
\expandafter\def\csname cvd@g2.pd.rawgat_st.P1.fpr_librispeech_tau50\endcsname{300}
\expandafter\def\csname cv@g2.pd.rawgat_st.P1.fpr_librispeech_tau90\endcsname{0.0833}
\expandafter\def\csname cvn@g2.pd.rawgat_st.P1.fpr_librispeech_tau90\endcsname{25}
\expandafter\def\csname cvd@g2.pd.rawgat_st.P1.fpr_librispeech_tau90\endcsname{300}
\expandafter\def\csname cv@g2.pd.rawgat_st.P2+A.det_cb_default_tau50\endcsname{0.0133}
\expandafter\def\csname cvn@g2.pd.rawgat_st.P2+A.det_cb_default_tau50\endcsname{4}
\expandafter\def\csname cvd@g2.pd.rawgat_st.P2+A.det_cb_default_tau50\endcsname{300}
\expandafter\def\csname cv@g2.pd.rawgat_st.P2+A.det_cb_default_tau90\endcsname{0.27}
\expandafter\def\csname cvn@g2.pd.rawgat_st.P2+A.det_cb_default_tau90\endcsname{81}
\expandafter\def\csname cvd@g2.pd.rawgat_st.P2+A.det_cb_default_tau90\endcsname{300}
\expandafter\def\csname cv@g2.pd.rawgat_st.P2+A.det_cb_pre_tau50\endcsname{0.0133}
\expandafter\def\csname cvn@g2.pd.rawgat_st.P2+A.det_cb_pre_tau50\endcsname{4}
\expandafter\def\csname cvd@g2.pd.rawgat_st.P2+A.det_cb_pre_tau50\endcsname{300}
\expandafter\def\csname cv@g2.pd.rawgat_st.P2+A.det_cb_pre_tau90\endcsname{0.23}
\expandafter\def\csname cvn@g2.pd.rawgat_st.P2+A.det_cb_pre_tau90\endcsname{69}
\expandafter\def\csname cvd@g2.pd.rawgat_st.P2+A.det_cb_pre_tau90\endcsname{300}
\expandafter\def\csname cv@g2.pd.rawgat_st.P2+A.det_spoof_asv_tau50\endcsname{0.195}
\expandafter\def\csname cvn@g2.pd.rawgat_st.P2+A.det_spoof_asv_tau50\endcsname{76}
\expandafter\def\csname cvd@g2.pd.rawgat_st.P2+A.det_spoof_asv_tau50\endcsname{390}
\expandafter\def\csname cv@g2.pd.rawgat_st.P2+A.det_spoof_asv_tau90\endcsname{0.628}
\expandafter\def\csname cvn@g2.pd.rawgat_st.P2+A.det_spoof_asv_tau90\endcsname{245}
\expandafter\def\csname cvd@g2.pd.rawgat_st.P2+A.det_spoof_asv_tau90\endcsname{390}
\expandafter\def\csname cv@g2.pd.rawgat_st.P2+A.eer_lib_vs_cb_default\endcsname{42.3\%}
\expandafter\def\csname cvd@g2.pd.rawgat_st.P2+A.eer_lib_vs_cb_default\endcsname{300+300}
\expandafter\def\csname cv@g2.pd.rawgat_st.P2+A.eer_test\endcsname{6.4\%}
\expandafter\def\csname cvd@g2.pd.rawgat_st.P2+A.eer_test\endcsname{390+390}
\expandafter\def\csname cv@g2.pd.rawgat_st.P2+A.fpr_bonafide_asv_tau50\endcsname{0}
\expandafter\def\csname cvn@g2.pd.rawgat_st.P2+A.fpr_bonafide_asv_tau50\endcsname{0}
\expandafter\def\csname cvd@g2.pd.rawgat_st.P2+A.fpr_bonafide_asv_tau50\endcsname{390}
\expandafter\def\csname cv@g2.pd.rawgat_st.P2+A.fpr_bonafide_asv_tau90\endcsname{0.0077}
\expandafter\def\csname cvn@g2.pd.rawgat_st.P2+A.fpr_bonafide_asv_tau90\endcsname{3}
\expandafter\def\csname cvd@g2.pd.rawgat_st.P2+A.fpr_bonafide_asv_tau90\endcsname{390}
\expandafter\def\csname cv@g2.pd.rawgat_st.P2+A.fpr_librispeech_tau50\endcsname{0.0133}
\expandafter\def\csname cvn@g2.pd.rawgat_st.P2+A.fpr_librispeech_tau50\endcsname{4}
\expandafter\def\csname cvd@g2.pd.rawgat_st.P2+A.fpr_librispeech_tau50\endcsname{300}
\expandafter\def\csname cv@g2.pd.rawgat_st.P2+A.fpr_librispeech_tau90\endcsname{0.12}
\expandafter\def\csname cvn@g2.pd.rawgat_st.P2+A.fpr_librispeech_tau90\endcsname{36}
\expandafter\def\csname cvd@g2.pd.rawgat_st.P2+A.fpr_librispeech_tau90\endcsname{300}
\expandafter\def\csname cv@g2.pd.rawgat_st.P2.det_cb_default_tau50\endcsname{0}
\expandafter\def\csname cvn@g2.pd.rawgat_st.P2.det_cb_default_tau50\endcsname{0}
\expandafter\def\csname cvd@g2.pd.rawgat_st.P2.det_cb_default_tau50\endcsname{300}
\expandafter\def\csname cv@g2.pd.rawgat_st.P2.det_cb_default_tau90\endcsname{0.193}
\expandafter\def\csname cvn@g2.pd.rawgat_st.P2.det_cb_default_tau90\endcsname{58}
\expandafter\def\csname cvd@g2.pd.rawgat_st.P2.det_cb_default_tau90\endcsname{300}
\expandafter\def\csname cv@g2.pd.rawgat_st.P2.det_cb_pre_tau50\endcsname{0.0033}
\expandafter\def\csname cvn@g2.pd.rawgat_st.P2.det_cb_pre_tau50\endcsname{1}
\expandafter\def\csname cvd@g2.pd.rawgat_st.P2.det_cb_pre_tau50\endcsname{300}
\expandafter\def\csname cv@g2.pd.rawgat_st.P2.det_cb_pre_tau90\endcsname{0.173}
\expandafter\def\csname cvn@g2.pd.rawgat_st.P2.det_cb_pre_tau90\endcsname{52}
\expandafter\def\csname cvd@g2.pd.rawgat_st.P2.det_cb_pre_tau90\endcsname{300}
\expandafter\def\csname cv@g2.pd.rawgat_st.P2.det_spoof_asv_tau50\endcsname{0.154}
\expandafter\def\csname cvn@g2.pd.rawgat_st.P2.det_spoof_asv_tau50\endcsname{60}
\expandafter\def\csname cvd@g2.pd.rawgat_st.P2.det_spoof_asv_tau50\endcsname{390}
\expandafter\def\csname cv@g2.pd.rawgat_st.P2.det_spoof_asv_tau90\endcsname{0.631}
\expandafter\def\csname cvn@g2.pd.rawgat_st.P2.det_spoof_asv_tau90\endcsname{246}
\expandafter\def\csname cvd@g2.pd.rawgat_st.P2.det_spoof_asv_tau90\endcsname{390}
\expandafter\def\csname cv@g2.pd.rawgat_st.P2.eer_lib_vs_cb_default\endcsname{41.0\%}
\expandafter\def\csname cvd@g2.pd.rawgat_st.P2.eer_lib_vs_cb_default\endcsname{300+300}
\expandafter\def\csname cv@g2.pd.rawgat_st.P2.eer_test\endcsname{6.9\%}
\expandafter\def\csname cvd@g2.pd.rawgat_st.P2.eer_test\endcsname{390+390}
\expandafter\def\csname cv@g2.pd.rawgat_st.P2.fpr_bonafide_asv_tau50\endcsname{0}
\expandafter\def\csname cvn@g2.pd.rawgat_st.P2.fpr_bonafide_asv_tau50\endcsname{0}
\expandafter\def\csname cvd@g2.pd.rawgat_st.P2.fpr_bonafide_asv_tau50\endcsname{390}
\expandafter\def\csname cv@g2.pd.rawgat_st.P2.fpr_bonafide_asv_tau90\endcsname{0.0026}
\expandafter\def\csname cvn@g2.pd.rawgat_st.P2.fpr_bonafide_asv_tau90\endcsname{1}
\expandafter\def\csname cvd@g2.pd.rawgat_st.P2.fpr_bonafide_asv_tau90\endcsname{390}
\expandafter\def\csname cv@g2.pd.rawgat_st.P2.fpr_librispeech_tau50\endcsname{0.0033}
\expandafter\def\csname cvn@g2.pd.rawgat_st.P2.fpr_librispeech_tau50\endcsname{1}
\expandafter\def\csname cvd@g2.pd.rawgat_st.P2.fpr_librispeech_tau50\endcsname{300}
\expandafter\def\csname cv@g2.pd.rawgat_st.P2.fpr_librispeech_tau90\endcsname{0.0633}
\expandafter\def\csname cvn@g2.pd.rawgat_st.P2.fpr_librispeech_tau90\endcsname{19}
\expandafter\def\csname cvd@g2.pd.rawgat_st.P2.fpr_librispeech_tau90\endcsname{300}
\expandafter\def\csname cv@g2.pd.rawgat_st.P3+A.det_cb_default_tau50\endcsname{0.0433}
\expandafter\def\csname cvn@g2.pd.rawgat_st.P3+A.det_cb_default_tau50\endcsname{13}
\expandafter\def\csname cvd@g2.pd.rawgat_st.P3+A.det_cb_default_tau50\endcsname{300}
\expandafter\def\csname cv@g2.pd.rawgat_st.P3+A.det_cb_default_tau90\endcsname{0.393}
\expandafter\def\csname cvn@g2.pd.rawgat_st.P3+A.det_cb_default_tau90\endcsname{118}
\expandafter\def\csname cvd@g2.pd.rawgat_st.P3+A.det_cb_default_tau90\endcsname{300}
\expandafter\def\csname cv@g2.pd.rawgat_st.P3+A.det_cb_pre_tau50\endcsname{0.03}
\expandafter\def\csname cvn@g2.pd.rawgat_st.P3+A.det_cb_pre_tau50\endcsname{9}
\expandafter\def\csname cvd@g2.pd.rawgat_st.P3+A.det_cb_pre_tau50\endcsname{300}
\expandafter\def\csname cv@g2.pd.rawgat_st.P3+A.det_cb_pre_tau90\endcsname{0.367}
\expandafter\def\csname cvn@g2.pd.rawgat_st.P3+A.det_cb_pre_tau90\endcsname{110}
\expandafter\def\csname cvd@g2.pd.rawgat_st.P3+A.det_cb_pre_tau90\endcsname{300}
\expandafter\def\csname cv@g2.pd.rawgat_st.P3+A.det_spoof_asv_tau50\endcsname{0.274}
\expandafter\def\csname cvn@g2.pd.rawgat_st.P3+A.det_spoof_asv_tau50\endcsname{107}
\expandafter\def\csname cvd@g2.pd.rawgat_st.P3+A.det_spoof_asv_tau50\endcsname{390}
\expandafter\def\csname cv@g2.pd.rawgat_st.P3+A.det_spoof_asv_tau90\endcsname{0.787}
\expandafter\def\csname cvn@g2.pd.rawgat_st.P3+A.det_spoof_asv_tau90\endcsname{307}
\expandafter\def\csname cvd@g2.pd.rawgat_st.P3+A.det_spoof_asv_tau90\endcsname{390}
\expandafter\def\csname cv@g2.pd.rawgat_st.P3+A.eer_lib_vs_cb_default\endcsname{43.0\%}
\expandafter\def\csname cvd@g2.pd.rawgat_st.P3+A.eer_lib_vs_cb_default\endcsname{300+300}
\expandafter\def\csname cv@g2.pd.rawgat_st.P3+A.eer_test\endcsname{5.6\%}
\expandafter\def\csname cvd@g2.pd.rawgat_st.P3+A.eer_test\endcsname{390+390}
\expandafter\def\csname cv@g2.pd.rawgat_st.P3+A.fpr_bonafide_asv_tau50\endcsname{0}
\expandafter\def\csname cvn@g2.pd.rawgat_st.P3+A.fpr_bonafide_asv_tau50\endcsname{0}
\expandafter\def\csname cvd@g2.pd.rawgat_st.P3+A.fpr_bonafide_asv_tau50\endcsname{390}
\expandafter\def\csname cv@g2.pd.rawgat_st.P3+A.fpr_bonafide_asv_tau90\endcsname{0.0154}
\expandafter\def\csname cvn@g2.pd.rawgat_st.P3+A.fpr_bonafide_asv_tau90\endcsname{6}
\expandafter\def\csname cvd@g2.pd.rawgat_st.P3+A.fpr_bonafide_asv_tau90\endcsname{390}
\expandafter\def\csname cv@g2.pd.rawgat_st.P3+A.fpr_librispeech_tau50\endcsname{0.0267}
\expandafter\def\csname cvn@g2.pd.rawgat_st.P3+A.fpr_librispeech_tau50\endcsname{8}
\expandafter\def\csname cvd@g2.pd.rawgat_st.P3+A.fpr_librispeech_tau50\endcsname{300}
\expandafter\def\csname cv@g2.pd.rawgat_st.P3+A.fpr_librispeech_tau90\endcsname{0.27}
\expandafter\def\csname cvn@g2.pd.rawgat_st.P3+A.fpr_librispeech_tau90\endcsname{81}
\expandafter\def\csname cvd@g2.pd.rawgat_st.P3+A.fpr_librispeech_tau90\endcsname{300}
\expandafter\def\csname cv@g2.pd.rawgat_st.P3.det_cb_default_tau50\endcsname{0.0133}
\expandafter\def\csname cvn@g2.pd.rawgat_st.P3.det_cb_default_tau50\endcsname{4}
\expandafter\def\csname cvd@g2.pd.rawgat_st.P3.det_cb_default_tau50\endcsname{300}
\expandafter\def\csname cv@g2.pd.rawgat_st.P3.det_cb_default_tau90\endcsname{0.337}
\expandafter\def\csname cvn@g2.pd.rawgat_st.P3.det_cb_default_tau90\endcsname{101}
\expandafter\def\csname cvd@g2.pd.rawgat_st.P3.det_cb_default_tau90\endcsname{300}
\expandafter\def\csname cv@g2.pd.rawgat_st.P3.det_cb_pre_tau50\endcsname{0.0067}
\expandafter\def\csname cvn@g2.pd.rawgat_st.P3.det_cb_pre_tau50\endcsname{2}
\expandafter\def\csname cvd@g2.pd.rawgat_st.P3.det_cb_pre_tau50\endcsname{300}
\expandafter\def\csname cv@g2.pd.rawgat_st.P3.det_cb_pre_tau90\endcsname{0.277}
\expandafter\def\csname cvn@g2.pd.rawgat_st.P3.det_cb_pre_tau90\endcsname{83}
\expandafter\def\csname cvd@g2.pd.rawgat_st.P3.det_cb_pre_tau90\endcsname{300}
\expandafter\def\csname cv@g2.pd.rawgat_st.P3.det_spoof_asv_tau50\endcsname{0.215}
\expandafter\def\csname cvn@g2.pd.rawgat_st.P3.det_spoof_asv_tau50\endcsname{84}
\expandafter\def\csname cvd@g2.pd.rawgat_st.P3.det_spoof_asv_tau50\endcsname{390}
\expandafter\def\csname cv@g2.pd.rawgat_st.P3.det_spoof_asv_tau90\endcsname{0.81}
\expandafter\def\csname cvn@g2.pd.rawgat_st.P3.det_spoof_asv_tau90\endcsname{316}
\expandafter\def\csname cvd@g2.pd.rawgat_st.P3.det_spoof_asv_tau90\endcsname{390}
\expandafter\def\csname cv@g2.pd.rawgat_st.P3.eer_lib_vs_cb_default\endcsname{41.3\%}
\expandafter\def\csname cvd@g2.pd.rawgat_st.P3.eer_lib_vs_cb_default\endcsname{300+300}
\expandafter\def\csname cv@g2.pd.rawgat_st.P3.eer_test\endcsname{4.4\%}
\expandafter\def\csname cvd@g2.pd.rawgat_st.P3.eer_test\endcsname{390+390}
\expandafter\def\csname cv@g2.pd.rawgat_st.P3.fpr_bonafide_asv_tau50\endcsname{0}
\expandafter\def\csname cvn@g2.pd.rawgat_st.P3.fpr_bonafide_asv_tau50\endcsname{0}
\expandafter\def\csname cvd@g2.pd.rawgat_st.P3.fpr_bonafide_asv_tau50\endcsname{390}
\expandafter\def\csname cv@g2.pd.rawgat_st.P3.fpr_bonafide_asv_tau90\endcsname{0.0026}
\expandafter\def\csname cvn@g2.pd.rawgat_st.P3.fpr_bonafide_asv_tau90\endcsname{1}
\expandafter\def\csname cvd@g2.pd.rawgat_st.P3.fpr_bonafide_asv_tau90\endcsname{390}
\expandafter\def\csname cv@g2.pd.rawgat_st.P3.fpr_librispeech_tau50\endcsname{0.02}
\expandafter\def\csname cvn@g2.pd.rawgat_st.P3.fpr_librispeech_tau50\endcsname{6}
\expandafter\def\csname cvd@g2.pd.rawgat_st.P3.fpr_librispeech_tau50\endcsname{300}
\expandafter\def\csname cv@g2.pd.rawgat_st.P3.fpr_librispeech_tau90\endcsname{0.193}
\expandafter\def\csname cvn@g2.pd.rawgat_st.P3.fpr_librispeech_tau90\endcsname{58}
\expandafter\def\csname cvd@g2.pd.rawgat_st.P3.fpr_librispeech_tau90\endcsname{300}
\expandafter\def\csname cv@g2.pd.rawgat_st.P4a+A.det_cb_default_tau50\endcsname{0.0733}
\expandafter\def\csname cvn@g2.pd.rawgat_st.P4a+A.det_cb_default_tau50\endcsname{22}
\expandafter\def\csname cvd@g2.pd.rawgat_st.P4a+A.det_cb_default_tau50\endcsname{300}
\expandafter\def\csname cv@g2.pd.rawgat_st.P4a+A.det_cb_default_tau90\endcsname{0.563}
\expandafter\def\csname cvn@g2.pd.rawgat_st.P4a+A.det_cb_default_tau90\endcsname{169}
\expandafter\def\csname cvd@g2.pd.rawgat_st.P4a+A.det_cb_default_tau90\endcsname{300}
\expandafter\def\csname cv@g2.pd.rawgat_st.P4a+A.det_cb_pre_tau50\endcsname{0.0467}
\expandafter\def\csname cvn@g2.pd.rawgat_st.P4a+A.det_cb_pre_tau50\endcsname{14}
\expandafter\def\csname cvd@g2.pd.rawgat_st.P4a+A.det_cb_pre_tau50\endcsname{300}
\expandafter\def\csname cv@g2.pd.rawgat_st.P4a+A.det_cb_pre_tau90\endcsname{0.487}
\expandafter\def\csname cvn@g2.pd.rawgat_st.P4a+A.det_cb_pre_tau90\endcsname{146}
\expandafter\def\csname cvd@g2.pd.rawgat_st.P4a+A.det_cb_pre_tau90\endcsname{300}
\expandafter\def\csname cv@g2.pd.rawgat_st.P4a+A.det_spoof_asv_tau50\endcsname{0.354}
\expandafter\def\csname cvn@g2.pd.rawgat_st.P4a+A.det_spoof_asv_tau50\endcsname{138}
\expandafter\def\csname cvd@g2.pd.rawgat_st.P4a+A.det_spoof_asv_tau50\endcsname{390}
\expandafter\def\csname cv@g2.pd.rawgat_st.P4a+A.det_spoof_asv_tau90\endcsname{0.867}
\expandafter\def\csname cvn@g2.pd.rawgat_st.P4a+A.det_spoof_asv_tau90\endcsname{338}
\expandafter\def\csname cvd@g2.pd.rawgat_st.P4a+A.det_spoof_asv_tau90\endcsname{390}
\expandafter\def\csname cv@g2.pd.rawgat_st.P4a+A.eer_lib_vs_cb_default\endcsname{42.7\%}
\expandafter\def\csname cvd@g2.pd.rawgat_st.P4a+A.eer_lib_vs_cb_default\endcsname{300+300}
\expandafter\def\csname cv@g2.pd.rawgat_st.P4a+A.eer_test\endcsname{9.2\%}
\expandafter\def\csname cvd@g2.pd.rawgat_st.P4a+A.eer_test\endcsname{390+390}
\expandafter\def\csname cv@g2.pd.rawgat_st.P4a+A.fpr_bonafide_asv_tau50\endcsname{0}
\expandafter\def\csname cvn@g2.pd.rawgat_st.P4a+A.fpr_bonafide_asv_tau50\endcsname{0}
\expandafter\def\csname cvd@g2.pd.rawgat_st.P4a+A.fpr_bonafide_asv_tau50\endcsname{390}
\expandafter\def\csname cv@g2.pd.rawgat_st.P4a+A.fpr_bonafide_asv_tau90\endcsname{0.0641}
\expandafter\def\csname cvn@g2.pd.rawgat_st.P4a+A.fpr_bonafide_asv_tau90\endcsname{25}
\expandafter\def\csname cvd@g2.pd.rawgat_st.P4a+A.fpr_bonafide_asv_tau90\endcsname{390}
\expandafter\def\csname cv@g2.pd.rawgat_st.P4a+A.fpr_librispeech_tau50\endcsname{0.0433}
\expandafter\def\csname cvn@g2.pd.rawgat_st.P4a+A.fpr_librispeech_tau50\endcsname{13}
\expandafter\def\csname cvd@g2.pd.rawgat_st.P4a+A.fpr_librispeech_tau50\endcsname{300}
\expandafter\def\csname cv@g2.pd.rawgat_st.P4a+A.fpr_librispeech_tau90\endcsname{0.42}
\expandafter\def\csname cvn@g2.pd.rawgat_st.P4a+A.fpr_librispeech_tau90\endcsname{126}
\expandafter\def\csname cvd@g2.pd.rawgat_st.P4a+A.fpr_librispeech_tau90\endcsname{300}
\expandafter\def\csname cv@g2.pd.rawgat_st.P4a.det_cb_default_tau50\endcsname{0.06}
\expandafter\def\csname cvn@g2.pd.rawgat_st.P4a.det_cb_default_tau50\endcsname{18}
\expandafter\def\csname cvd@g2.pd.rawgat_st.P4a.det_cb_default_tau50\endcsname{300}
\expandafter\def\csname cv@g2.pd.rawgat_st.P4a.det_cb_default_tau90\endcsname{0.473}
\expandafter\def\csname cvn@g2.pd.rawgat_st.P4a.det_cb_default_tau90\endcsname{142}
\expandafter\def\csname cvd@g2.pd.rawgat_st.P4a.det_cb_default_tau90\endcsname{300}
\expandafter\def\csname cv@g2.pd.rawgat_st.P4a.det_cb_pre_tau50\endcsname{0.0367}
\expandafter\def\csname cvn@g2.pd.rawgat_st.P4a.det_cb_pre_tau50\endcsname{11}
\expandafter\def\csname cvd@g2.pd.rawgat_st.P4a.det_cb_pre_tau50\endcsname{300}
\expandafter\def\csname cv@g2.pd.rawgat_st.P4a.det_cb_pre_tau90\endcsname{0.413}
\expandafter\def\csname cvn@g2.pd.rawgat_st.P4a.det_cb_pre_tau90\endcsname{124}
\expandafter\def\csname cvd@g2.pd.rawgat_st.P4a.det_cb_pre_tau90\endcsname{300}
\expandafter\def\csname cv@g2.pd.rawgat_st.P4a.det_spoof_asv_tau50\endcsname{0.282}
\expandafter\def\csname cvn@g2.pd.rawgat_st.P4a.det_spoof_asv_tau50\endcsname{110}
\expandafter\def\csname cvd@g2.pd.rawgat_st.P4a.det_spoof_asv_tau50\endcsname{390}
\expandafter\def\csname cv@g2.pd.rawgat_st.P4a.det_spoof_asv_tau90\endcsname{0.874}
\expandafter\def\csname cvn@g2.pd.rawgat_st.P4a.det_spoof_asv_tau90\endcsname{341}
\expandafter\def\csname cvd@g2.pd.rawgat_st.P4a.det_spoof_asv_tau90\endcsname{390}
\expandafter\def\csname cv@g2.pd.rawgat_st.P4a.eer_lib_vs_cb_default\endcsname{42.7\%}
\expandafter\def\csname cvd@g2.pd.rawgat_st.P4a.eer_lib_vs_cb_default\endcsname{300+300}
\expandafter\def\csname cv@g2.pd.rawgat_st.P4a.eer_test\endcsname{7.2\%}
\expandafter\def\csname cvd@g2.pd.rawgat_st.P4a.eer_test\endcsname{390+390}
\expandafter\def\csname cv@g2.pd.rawgat_st.P4a.fpr_bonafide_asv_tau50\endcsname{0}
\expandafter\def\csname cvn@g2.pd.rawgat_st.P4a.fpr_bonafide_asv_tau50\endcsname{0}
\expandafter\def\csname cvd@g2.pd.rawgat_st.P4a.fpr_bonafide_asv_tau50\endcsname{390}
\expandafter\def\csname cv@g2.pd.rawgat_st.P4a.fpr_bonafide_asv_tau90\endcsname{0.0359}
\expandafter\def\csname cvn@g2.pd.rawgat_st.P4a.fpr_bonafide_asv_tau90\endcsname{14}
\expandafter\def\csname cvd@g2.pd.rawgat_st.P4a.fpr_bonafide_asv_tau90\endcsname{390}
\expandafter\def\csname cv@g2.pd.rawgat_st.P4a.fpr_librispeech_tau50\endcsname{0.0233}
\expandafter\def\csname cvn@g2.pd.rawgat_st.P4a.fpr_librispeech_tau50\endcsname{7}
\expandafter\def\csname cvd@g2.pd.rawgat_st.P4a.fpr_librispeech_tau50\endcsname{300}
\expandafter\def\csname cv@g2.pd.rawgat_st.P4a.fpr_librispeech_tau90\endcsname{0.297}
\expandafter\def\csname cvn@g2.pd.rawgat_st.P4a.fpr_librispeech_tau90\endcsname{89}
\expandafter\def\csname cvd@g2.pd.rawgat_st.P4a.fpr_librispeech_tau90\endcsname{300}
\expandafter\def\csname cv@g2.pd.rawgat_st.clean.det_cb_default_tau50\endcsname{0}
\expandafter\def\csname cvn@g2.pd.rawgat_st.clean.det_cb_default_tau50\endcsname{0}
\expandafter\def\csname cvd@g2.pd.rawgat_st.clean.det_cb_default_tau50\endcsname{300}
\expandafter\def\csname cv@g2.pd.rawgat_st.clean.det_cb_default_tau90\endcsname{0.127}
\expandafter\def\csname cvn@g2.pd.rawgat_st.clean.det_cb_default_tau90\endcsname{38}
\expandafter\def\csname cvd@g2.pd.rawgat_st.clean.det_cb_default_tau90\endcsname{300}
\expandafter\def\csname cv@g2.pd.rawgat_st.clean.det_cb_pre_tau50\endcsname{0}
\expandafter\def\csname cvn@g2.pd.rawgat_st.clean.det_cb_pre_tau50\endcsname{0}
\expandafter\def\csname cvd@g2.pd.rawgat_st.clean.det_cb_pre_tau50\endcsname{300}
\expandafter\def\csname cv@g2.pd.rawgat_st.clean.det_cb_pre_tau90\endcsname{0.123}
\expandafter\def\csname cvn@g2.pd.rawgat_st.clean.det_cb_pre_tau90\endcsname{37}
\expandafter\def\csname cvd@g2.pd.rawgat_st.clean.det_cb_pre_tau90\endcsname{300}
\expandafter\def\csname cv@g2.pd.rawgat_st.clean.det_spoof_asv_tau50\endcsname{0.42}
\expandafter\def\csname cvn@g2.pd.rawgat_st.clean.det_spoof_asv_tau50\endcsname{164}
\expandafter\def\csname cvd@g2.pd.rawgat_st.clean.det_spoof_asv_tau50\endcsname{390}
\expandafter\def\csname cv@g2.pd.rawgat_st.clean.det_spoof_asv_tau90\endcsname{0.864}
\expandafter\def\csname cvn@g2.pd.rawgat_st.clean.det_spoof_asv_tau90\endcsname{337}
\expandafter\def\csname cvd@g2.pd.rawgat_st.clean.det_spoof_asv_tau90\endcsname{390}
\expandafter\def\csname cv@g2.pd.rawgat_st.clean.eer_lib_vs_cb_default\endcsname{41.7\%}
\expandafter\def\csname cvd@g2.pd.rawgat_st.clean.eer_lib_vs_cb_default\endcsname{300+300}
\expandafter\def\csname cv@g2.pd.rawgat_st.clean.eer_test\endcsname{1.8\%}
\expandafter\def\csname cvd@g2.pd.rawgat_st.clean.eer_test\endcsname{390+390}
\expandafter\def\csname cv@g2.pd.rawgat_st.clean.fpr_bonafide_asv_tau50\endcsname{0.0026}
\expandafter\def\csname cvn@g2.pd.rawgat_st.clean.fpr_bonafide_asv_tau50\endcsname{1}
\expandafter\def\csname cvd@g2.pd.rawgat_st.clean.fpr_bonafide_asv_tau50\endcsname{390}
\expandafter\def\csname cv@g2.pd.rawgat_st.clean.fpr_bonafide_asv_tau90\endcsname{0.0051}
\expandafter\def\csname cvn@g2.pd.rawgat_st.clean.fpr_bonafide_asv_tau90\endcsname{2}
\expandafter\def\csname cvd@g2.pd.rawgat_st.clean.fpr_bonafide_asv_tau90\endcsname{390}
\expandafter\def\csname cv@g2.pd.rawgat_st.clean.fpr_librispeech_tau50\endcsname{0.0033}
\expandafter\def\csname cvn@g2.pd.rawgat_st.clean.fpr_librispeech_tau50\endcsname{1}
\expandafter\def\csname cvd@g2.pd.rawgat_st.clean.fpr_librispeech_tau50\endcsname{300}
\expandafter\def\csname cv@g2.pd.rawgat_st.clean.fpr_librispeech_tau90\endcsname{0.06}
\expandafter\def\csname cvn@g2.pd.rawgat_st.clean.fpr_librispeech_tau90\endcsname{18}
\expandafter\def\csname cvd@g2.pd.rawgat_st.clean.fpr_librispeech_tau90\endcsname{300}
\expandafter\def\csname cv@g2.pd.rawgat_st.eer_clean_full\endcsname{1.3\%}
\expandafter\def\csname cvd@g2.pd.rawgat_st.eer_clean_full\endcsname{1560+1560}
\expandafter\def\csname cv@g2.pd.rawgat_st.eer_clean_test_eval\endcsname{1.8\%}
\expandafter\def\csname cvd@g2.pd.rawgat_st.eer_clean_test_eval\endcsname{390+390}
\expandafter\def\csname cv@g2.pd.ssl_aasist.C0.det_cb_default_tau50\endcsname{0.0067}
\expandafter\def\csname cvn@g2.pd.ssl_aasist.C0.det_cb_default_tau50\endcsname{2}
\expandafter\def\csname cvd@g2.pd.ssl_aasist.C0.det_cb_default_tau50\endcsname{300}
\expandafter\def\csname cv@g2.pd.ssl_aasist.C0.det_cb_default_tau90\endcsname{0.14}
\expandafter\def\csname cvn@g2.pd.ssl_aasist.C0.det_cb_default_tau90\endcsname{42}
\expandafter\def\csname cvd@g2.pd.ssl_aasist.C0.det_cb_default_tau90\endcsname{300}
\expandafter\def\csname cv@g2.pd.ssl_aasist.C0.det_spoof_asv_tau50\endcsname{0.52}
\expandafter\def\csname cvn@g2.pd.ssl_aasist.C0.det_spoof_asv_tau50\endcsname{203}
\expandafter\def\csname cvd@g2.pd.ssl_aasist.C0.det_spoof_asv_tau50\endcsname{390}
\expandafter\def\csname cv@g2.pd.ssl_aasist.C0.det_spoof_asv_tau90\endcsname{0.867}
\expandafter\def\csname cvn@g2.pd.ssl_aasist.C0.det_spoof_asv_tau90\endcsname{338}
\expandafter\def\csname cvd@g2.pd.ssl_aasist.C0.det_spoof_asv_tau90\endcsname{390}
\expandafter\def\csname cv@g2.pd.ssl_aasist.C0.eer_lib_vs_cb_default\endcsname{22.3\%}
\expandafter\def\csname cvd@g2.pd.ssl_aasist.C0.eer_lib_vs_cb_default\endcsname{300+300}
\expandafter\def\csname cv@g2.pd.ssl_aasist.C0.eer_test\endcsname{0.3\%}
\expandafter\def\csname cvd@g2.pd.ssl_aasist.C0.eer_test\endcsname{390+390}
\expandafter\def\csname cv@g2.pd.ssl_aasist.C0.fpr_bonafide_asv_tau50\endcsname{0}
\expandafter\def\csname cvn@g2.pd.ssl_aasist.C0.fpr_bonafide_asv_tau50\endcsname{0}
\expandafter\def\csname cvd@g2.pd.ssl_aasist.C0.fpr_bonafide_asv_tau50\endcsname{390}
\expandafter\def\csname cv@g2.pd.ssl_aasist.C0.fpr_bonafide_asv_tau90\endcsname{0}
\expandafter\def\csname cvn@g2.pd.ssl_aasist.C0.fpr_bonafide_asv_tau90\endcsname{0}
\expandafter\def\csname cvd@g2.pd.ssl_aasist.C0.fpr_bonafide_asv_tau90\endcsname{390}
\expandafter\def\csname cv@g2.pd.ssl_aasist.C0.fpr_librispeech_tau50\endcsname{0.0033}
\expandafter\def\csname cvn@g2.pd.ssl_aasist.C0.fpr_librispeech_tau50\endcsname{1}
\expandafter\def\csname cvd@g2.pd.ssl_aasist.C0.fpr_librispeech_tau50\endcsname{300}
\expandafter\def\csname cv@g2.pd.ssl_aasist.C0.fpr_librispeech_tau90\endcsname{0.0233}
\expandafter\def\csname cvn@g2.pd.ssl_aasist.C0.fpr_librispeech_tau90\endcsname{7}
\expandafter\def\csname cvd@g2.pd.ssl_aasist.C0.fpr_librispeech_tau90\endcsname{300}
\expandafter\def\csname cv@g2.pd.ssl_aasist.P1.det_cb_default_tau50\endcsname{0.05}
\expandafter\def\csname cvn@g2.pd.ssl_aasist.P1.det_cb_default_tau50\endcsname{15}
\expandafter\def\csname cvd@g2.pd.ssl_aasist.P1.det_cb_default_tau50\endcsname{300}
\expandafter\def\csname cv@g2.pd.ssl_aasist.P1.det_cb_default_tau90\endcsname{0.38}
\expandafter\def\csname cvn@g2.pd.ssl_aasist.P1.det_cb_default_tau90\endcsname{114}
\expandafter\def\csname cvd@g2.pd.ssl_aasist.P1.det_cb_default_tau90\endcsname{300}
\expandafter\def\csname cv@g2.pd.ssl_aasist.P1.det_spoof_asv_tau50\endcsname{0.805}
\expandafter\def\csname cvn@g2.pd.ssl_aasist.P1.det_spoof_asv_tau50\endcsname{314}
\expandafter\def\csname cvd@g2.pd.ssl_aasist.P1.det_spoof_asv_tau50\endcsname{390}
\expandafter\def\csname cv@g2.pd.ssl_aasist.P1.det_spoof_asv_tau90\endcsname{0.967}
\expandafter\def\csname cvn@g2.pd.ssl_aasist.P1.det_spoof_asv_tau90\endcsname{377}
\expandafter\def\csname cvd@g2.pd.ssl_aasist.P1.det_spoof_asv_tau90\endcsname{390}
\expandafter\def\csname cv@g2.pd.ssl_aasist.P1.eer_lib_vs_cb_default\endcsname{24.0\%}
\expandafter\def\csname cvd@g2.pd.ssl_aasist.P1.eer_lib_vs_cb_default\endcsname{300+300}
\expandafter\def\csname cv@g2.pd.ssl_aasist.P1.eer_test\endcsname{0.3\%}
\expandafter\def\csname cvd@g2.pd.ssl_aasist.P1.eer_test\endcsname{390+390}
\expandafter\def\csname cv@g2.pd.ssl_aasist.P1.fpr_bonafide_asv_tau50\endcsname{0}
\expandafter\def\csname cvn@g2.pd.ssl_aasist.P1.fpr_bonafide_asv_tau50\endcsname{0}
\expandafter\def\csname cvd@g2.pd.ssl_aasist.P1.fpr_bonafide_asv_tau50\endcsname{390}
\expandafter\def\csname cv@g2.pd.ssl_aasist.P1.fpr_bonafide_asv_tau90\endcsname{0}
\expandafter\def\csname cvn@g2.pd.ssl_aasist.P1.fpr_bonafide_asv_tau90\endcsname{0}
\expandafter\def\csname cvd@g2.pd.ssl_aasist.P1.fpr_bonafide_asv_tau90\endcsname{390}
\expandafter\def\csname cv@g2.pd.ssl_aasist.P1.fpr_librispeech_tau50\endcsname{0.02}
\expandafter\def\csname cvn@g2.pd.ssl_aasist.P1.fpr_librispeech_tau50\endcsname{6}
\expandafter\def\csname cvd@g2.pd.ssl_aasist.P1.fpr_librispeech_tau50\endcsname{300}
\expandafter\def\csname cv@g2.pd.ssl_aasist.P1.fpr_librispeech_tau90\endcsname{0.09}
\expandafter\def\csname cvn@g2.pd.ssl_aasist.P1.fpr_librispeech_tau90\endcsname{27}
\expandafter\def\csname cvd@g2.pd.ssl_aasist.P1.fpr_librispeech_tau90\endcsname{300}
\expandafter\def\csname cv@g2.pd.ssl_aasist.P2.det_cb_default_tau50\endcsname{0.0267}
\expandafter\def\csname cvn@g2.pd.ssl_aasist.P2.det_cb_default_tau50\endcsname{8}
\expandafter\def\csname cvd@g2.pd.ssl_aasist.P2.det_cb_default_tau50\endcsname{300}
\expandafter\def\csname cv@g2.pd.ssl_aasist.P2.det_cb_default_tau90\endcsname{0.343}
\expandafter\def\csname cvn@g2.pd.ssl_aasist.P2.det_cb_default_tau90\endcsname{103}
\expandafter\def\csname cvd@g2.pd.ssl_aasist.P2.det_cb_default_tau90\endcsname{300}
\expandafter\def\csname cv@g2.pd.ssl_aasist.P2.det_spoof_asv_tau50\endcsname{0.7}
\expandafter\def\csname cvn@g2.pd.ssl_aasist.P2.det_spoof_asv_tau50\endcsname{273}
\expandafter\def\csname cvd@g2.pd.ssl_aasist.P2.det_spoof_asv_tau50\endcsname{390}
\expandafter\def\csname cv@g2.pd.ssl_aasist.P2.det_spoof_asv_tau90\endcsname{0.933}
\expandafter\def\csname cvn@g2.pd.ssl_aasist.P2.det_spoof_asv_tau90\endcsname{364}
\expandafter\def\csname cvd@g2.pd.ssl_aasist.P2.det_spoof_asv_tau90\endcsname{390}
\expandafter\def\csname cv@g2.pd.ssl_aasist.P2.eer_lib_vs_cb_default\endcsname{23.0\%}
\expandafter\def\csname cvd@g2.pd.ssl_aasist.P2.eer_lib_vs_cb_default\endcsname{300+300}
\expandafter\def\csname cv@g2.pd.ssl_aasist.P2.eer_test\endcsname{0.3\%}
\expandafter\def\csname cvd@g2.pd.ssl_aasist.P2.eer_test\endcsname{390+390}
\expandafter\def\csname cv@g2.pd.ssl_aasist.P2.fpr_bonafide_asv_tau50\endcsname{0}
\expandafter\def\csname cvn@g2.pd.ssl_aasist.P2.fpr_bonafide_asv_tau50\endcsname{0}
\expandafter\def\csname cvd@g2.pd.ssl_aasist.P2.fpr_bonafide_asv_tau50\endcsname{390}
\expandafter\def\csname cv@g2.pd.ssl_aasist.P2.fpr_bonafide_asv_tau90\endcsname{0}
\expandafter\def\csname cvn@g2.pd.ssl_aasist.P2.fpr_bonafide_asv_tau90\endcsname{0}
\expandafter\def\csname cvd@g2.pd.ssl_aasist.P2.fpr_bonafide_asv_tau90\endcsname{390}
\expandafter\def\csname cv@g2.pd.ssl_aasist.P2.fpr_librispeech_tau50\endcsname{0.01}
\expandafter\def\csname cvn@g2.pd.ssl_aasist.P2.fpr_librispeech_tau50\endcsname{3}
\expandafter\def\csname cvd@g2.pd.ssl_aasist.P2.fpr_librispeech_tau50\endcsname{300}
\expandafter\def\csname cv@g2.pd.ssl_aasist.P2.fpr_librispeech_tau90\endcsname{0.0667}
\expandafter\def\csname cvn@g2.pd.ssl_aasist.P2.fpr_librispeech_tau90\endcsname{20}
\expandafter\def\csname cvd@g2.pd.ssl_aasist.P2.fpr_librispeech_tau90\endcsname{300}
\expandafter\def\csname cv@g2.pd.ssl_aasist.P3.det_cb_default_tau50\endcsname{0.0633}
\expandafter\def\csname cvn@g2.pd.ssl_aasist.P3.det_cb_default_tau50\endcsname{19}
\expandafter\def\csname cvd@g2.pd.ssl_aasist.P3.det_cb_default_tau50\endcsname{300}
\expandafter\def\csname cv@g2.pd.ssl_aasist.P3.det_cb_default_tau90\endcsname{0.41}
\expandafter\def\csname cvn@g2.pd.ssl_aasist.P3.det_cb_default_tau90\endcsname{123}
\expandafter\def\csname cvd@g2.pd.ssl_aasist.P3.det_cb_default_tau90\endcsname{300}
\expandafter\def\csname cv@g2.pd.ssl_aasist.P3.det_spoof_asv_tau50\endcsname{0.808}
\expandafter\def\csname cvn@g2.pd.ssl_aasist.P3.det_spoof_asv_tau50\endcsname{315}
\expandafter\def\csname cvd@g2.pd.ssl_aasist.P3.det_spoof_asv_tau50\endcsname{390}
\expandafter\def\csname cv@g2.pd.ssl_aasist.P3.det_spoof_asv_tau90\endcsname{0.974}
\expandafter\def\csname cvn@g2.pd.ssl_aasist.P3.det_spoof_asv_tau90\endcsname{380}
\expandafter\def\csname cvd@g2.pd.ssl_aasist.P3.det_spoof_asv_tau90\endcsname{390}
\expandafter\def\csname cv@g2.pd.ssl_aasist.P3.eer_lib_vs_cb_default\endcsname{26.3\%}
\expandafter\def\csname cvd@g2.pd.ssl_aasist.P3.eer_lib_vs_cb_default\endcsname{300+300}
\expandafter\def\csname cv@g2.pd.ssl_aasist.P3.eer_test\endcsname{0.3\%}
\expandafter\def\csname cvd@g2.pd.ssl_aasist.P3.eer_test\endcsname{390+390}
\expandafter\def\csname cv@g2.pd.ssl_aasist.P3.fpr_bonafide_asv_tau50\endcsname{0}
\expandafter\def\csname cvn@g2.pd.ssl_aasist.P3.fpr_bonafide_asv_tau50\endcsname{0}
\expandafter\def\csname cvd@g2.pd.ssl_aasist.P3.fpr_bonafide_asv_tau50\endcsname{390}
\expandafter\def\csname cv@g2.pd.ssl_aasist.P3.fpr_bonafide_asv_tau90\endcsname{0}
\expandafter\def\csname cvn@g2.pd.ssl_aasist.P3.fpr_bonafide_asv_tau90\endcsname{0}
\expandafter\def\csname cvd@g2.pd.ssl_aasist.P3.fpr_bonafide_asv_tau90\endcsname{390}
\expandafter\def\csname cv@g2.pd.ssl_aasist.P3.fpr_librispeech_tau50\endcsname{0.0433}
\expandafter\def\csname cvn@g2.pd.ssl_aasist.P3.fpr_librispeech_tau50\endcsname{13}
\expandafter\def\csname cvd@g2.pd.ssl_aasist.P3.fpr_librispeech_tau50\endcsname{300}
\expandafter\def\csname cv@g2.pd.ssl_aasist.P3.fpr_librispeech_tau90\endcsname{0.123}
\expandafter\def\csname cvn@g2.pd.ssl_aasist.P3.fpr_librispeech_tau90\endcsname{37}
\expandafter\def\csname cvd@g2.pd.ssl_aasist.P3.fpr_librispeech_tau90\endcsname{300}
\expandafter\def\csname cv@g2.pd.ssl_aasist.P4a.det_cb_default_tau50\endcsname{0.133}
\expandafter\def\csname cvn@g2.pd.ssl_aasist.P4a.det_cb_default_tau50\endcsname{40}
\expandafter\def\csname cvd@g2.pd.ssl_aasist.P4a.det_cb_default_tau50\endcsname{300}
\expandafter\def\csname cv@g2.pd.ssl_aasist.P4a.det_cb_default_tau90\endcsname{0.603}
\expandafter\def\csname cvn@g2.pd.ssl_aasist.P4a.det_cb_default_tau90\endcsname{181}
\expandafter\def\csname cvd@g2.pd.ssl_aasist.P4a.det_cb_default_tau90\endcsname{300}
\expandafter\def\csname cv@g2.pd.ssl_aasist.P4a.det_spoof_asv_tau50\endcsname{0.864}
\expandafter\def\csname cvn@g2.pd.ssl_aasist.P4a.det_spoof_asv_tau50\endcsname{337}
\expandafter\def\csname cvd@g2.pd.ssl_aasist.P4a.det_spoof_asv_tau50\endcsname{390}
\expandafter\def\csname cv@g2.pd.ssl_aasist.P4a.det_spoof_asv_tau90\endcsname{0.987}
\expandafter\def\csname cvn@g2.pd.ssl_aasist.P4a.det_spoof_asv_tau90\endcsname{385}
\expandafter\def\csname cvd@g2.pd.ssl_aasist.P4a.det_spoof_asv_tau90\endcsname{390}
\expandafter\def\csname cv@g2.pd.ssl_aasist.P4a.eer_lib_vs_cb_default\endcsname{32.7\%}
\expandafter\def\csname cvd@g2.pd.ssl_aasist.P4a.eer_lib_vs_cb_default\endcsname{300+300}
\expandafter\def\csname cv@g2.pd.ssl_aasist.P4a.eer_test\endcsname{0.5\%}
\expandafter\def\csname cvd@g2.pd.ssl_aasist.P4a.eer_test\endcsname{390+390}
\expandafter\def\csname cv@g2.pd.ssl_aasist.P4a.fpr_bonafide_asv_tau50\endcsname{0}
\expandafter\def\csname cvn@g2.pd.ssl_aasist.P4a.fpr_bonafide_asv_tau50\endcsname{0}
\expandafter\def\csname cvd@g2.pd.ssl_aasist.P4a.fpr_bonafide_asv_tau50\endcsname{390}
\expandafter\def\csname cv@g2.pd.ssl_aasist.P4a.fpr_bonafide_asv_tau90\endcsname{0.0026}
\expandafter\def\csname cvn@g2.pd.ssl_aasist.P4a.fpr_bonafide_asv_tau90\endcsname{1}
\expandafter\def\csname cvd@g2.pd.ssl_aasist.P4a.fpr_bonafide_asv_tau90\endcsname{390}
\expandafter\def\csname cv@g2.pd.ssl_aasist.P4a.fpr_librispeech_tau50\endcsname{0.127}
\expandafter\def\csname cvn@g2.pd.ssl_aasist.P4a.fpr_librispeech_tau50\endcsname{38}
\expandafter\def\csname cvd@g2.pd.ssl_aasist.P4a.fpr_librispeech_tau50\endcsname{300}
\expandafter\def\csname cv@g2.pd.ssl_aasist.P4a.fpr_librispeech_tau90\endcsname{0.26}
\expandafter\def\csname cvn@g2.pd.ssl_aasist.P4a.fpr_librispeech_tau90\endcsname{78}
\expandafter\def\csname cvd@g2.pd.ssl_aasist.P4a.fpr_librispeech_tau90\endcsname{300}
\expandafter\def\csname cv@g2.pd.ssl_aasist.clean.det_cb_default_tau50\endcsname{0.0067}
\expandafter\def\csname cvn@g2.pd.ssl_aasist.clean.det_cb_default_tau50\endcsname{2}
\expandafter\def\csname cvd@g2.pd.ssl_aasist.clean.det_cb_default_tau50\endcsname{300}
\expandafter\def\csname cv@g2.pd.ssl_aasist.clean.det_cb_default_tau90\endcsname{0.14}
\expandafter\def\csname cvn@g2.pd.ssl_aasist.clean.det_cb_default_tau90\endcsname{42}
\expandafter\def\csname cvd@g2.pd.ssl_aasist.clean.det_cb_default_tau90\endcsname{300}
\expandafter\def\csname cv@g2.pd.ssl_aasist.clean.det_spoof_asv_tau50\endcsname{0.492}
\expandafter\def\csname cvn@g2.pd.ssl_aasist.clean.det_spoof_asv_tau50\endcsname{192}
\expandafter\def\csname cvd@g2.pd.ssl_aasist.clean.det_spoof_asv_tau50\endcsname{390}
\expandafter\def\csname cv@g2.pd.ssl_aasist.clean.det_spoof_asv_tau90\endcsname{0.915}
\expandafter\def\csname cvn@g2.pd.ssl_aasist.clean.det_spoof_asv_tau90\endcsname{357}
\expandafter\def\csname cvd@g2.pd.ssl_aasist.clean.det_spoof_asv_tau90\endcsname{390}
\expandafter\def\csname cv@g2.pd.ssl_aasist.clean.eer_lib_vs_cb_default\endcsname{22.3\%}
\expandafter\def\csname cvd@g2.pd.ssl_aasist.clean.eer_lib_vs_cb_default\endcsname{300+300}
\expandafter\def\csname cv@g2.pd.ssl_aasist.clean.eer_test\endcsname{0.3\%}
\expandafter\def\csname cvd@g2.pd.ssl_aasist.clean.eer_test\endcsname{390+390}
\expandafter\def\csname cv@g2.pd.ssl_aasist.clean.fpr_bonafide_asv_tau50\endcsname{0}
\expandafter\def\csname cvn@g2.pd.ssl_aasist.clean.fpr_bonafide_asv_tau50\endcsname{0}
\expandafter\def\csname cvd@g2.pd.ssl_aasist.clean.fpr_bonafide_asv_tau50\endcsname{390}
\expandafter\def\csname cv@g2.pd.ssl_aasist.clean.fpr_bonafide_asv_tau90\endcsname{0}
\expandafter\def\csname cvn@g2.pd.ssl_aasist.clean.fpr_bonafide_asv_tau90\endcsname{0}
\expandafter\def\csname cvd@g2.pd.ssl_aasist.clean.fpr_bonafide_asv_tau90\endcsname{390}
\expandafter\def\csname cv@g2.pd.ssl_aasist.clean.fpr_librispeech_tau50\endcsname{0.0033}
\expandafter\def\csname cvn@g2.pd.ssl_aasist.clean.fpr_librispeech_tau50\endcsname{1}
\expandafter\def\csname cvd@g2.pd.ssl_aasist.clean.fpr_librispeech_tau50\endcsname{300}
\expandafter\def\csname cv@g2.pd.ssl_aasist.clean.fpr_librispeech_tau90\endcsname{0.0233}
\expandafter\def\csname cvn@g2.pd.ssl_aasist.clean.fpr_librispeech_tau90\endcsname{7}
\expandafter\def\csname cvd@g2.pd.ssl_aasist.clean.fpr_librispeech_tau90\endcsname{300}
\expandafter\def\csname cv@g2.pd.ssl_aasist.eer_clean_test_eval\endcsname{0.3\%}
\expandafter\def\csname cvd@g2.pd.ssl_aasist.eer_clean_test_eval\endcsname{390+390}
\expandafter\def\csname cv@g2.pd.xlsr_gustking.C0.det_cb_default_tau50\endcsname{0.02}
\expandafter\def\csname cvn@g2.pd.xlsr_gustking.C0.det_cb_default_tau50\endcsname{6}
\expandafter\def\csname cvd@g2.pd.xlsr_gustking.C0.det_cb_default_tau50\endcsname{300}
\expandafter\def\csname cv@g2.pd.xlsr_gustking.C0.det_cb_default_tau90\endcsname{0.273}
\expandafter\def\csname cvn@g2.pd.xlsr_gustking.C0.det_cb_default_tau90\endcsname{82}
\expandafter\def\csname cvd@g2.pd.xlsr_gustking.C0.det_cb_default_tau90\endcsname{300}
\expandafter\def\csname cv@g2.pd.xlsr_gustking.C0.det_spoof_asv_tau50\endcsname{0.454}
\expandafter\def\csname cvn@g2.pd.xlsr_gustking.C0.det_spoof_asv_tau50\endcsname{177}
\expandafter\def\csname cvd@g2.pd.xlsr_gustking.C0.det_spoof_asv_tau50\endcsname{390}
\expandafter\def\csname cv@g2.pd.xlsr_gustking.C0.det_spoof_asv_tau90\endcsname{0.856}
\expandafter\def\csname cvn@g2.pd.xlsr_gustking.C0.det_spoof_asv_tau90\endcsname{334}
\expandafter\def\csname cvd@g2.pd.xlsr_gustking.C0.det_spoof_asv_tau90\endcsname{390}
\expandafter\def\csname cv@g2.pd.xlsr_gustking.C0.eer_lib_vs_cb_default\endcsname{29.7\%}
\expandafter\def\csname cvd@g2.pd.xlsr_gustking.C0.eer_lib_vs_cb_default\endcsname{300+300}
\expandafter\def\csname cv@g2.pd.xlsr_gustking.C0.eer_test\endcsname{0.3\%}
\expandafter\def\csname cvd@g2.pd.xlsr_gustking.C0.eer_test\endcsname{390+390}
\expandafter\def\csname cv@g2.pd.xlsr_gustking.C0.fpr_bonafide_asv_tau50\endcsname{0}
\expandafter\def\csname cvn@g2.pd.xlsr_gustking.C0.fpr_bonafide_asv_tau50\endcsname{0}
\expandafter\def\csname cvd@g2.pd.xlsr_gustking.C0.fpr_bonafide_asv_tau50\endcsname{390}
\expandafter\def\csname cv@g2.pd.xlsr_gustking.C0.fpr_bonafide_asv_tau90\endcsname{0}
\expandafter\def\csname cvn@g2.pd.xlsr_gustking.C0.fpr_bonafide_asv_tau90\endcsname{0}
\expandafter\def\csname cvd@g2.pd.xlsr_gustking.C0.fpr_bonafide_asv_tau90\endcsname{390}
\expandafter\def\csname cv@g2.pd.xlsr_gustking.C0.fpr_librispeech_tau50\endcsname{0}
\expandafter\def\csname cvn@g2.pd.xlsr_gustking.C0.fpr_librispeech_tau50\endcsname{0}
\expandafter\def\csname cvd@g2.pd.xlsr_gustking.C0.fpr_librispeech_tau50\endcsname{300}
\expandafter\def\csname cv@g2.pd.xlsr_gustking.C0.fpr_librispeech_tau90\endcsname{0.03}
\expandafter\def\csname cvn@g2.pd.xlsr_gustking.C0.fpr_librispeech_tau90\endcsname{9}
\expandafter\def\csname cvd@g2.pd.xlsr_gustking.C0.fpr_librispeech_tau90\endcsname{300}
\expandafter\def\csname cv@g2.pd.xlsr_gustking.P1.det_cb_default_tau50\endcsname{0.1}
\expandafter\def\csname cvn@g2.pd.xlsr_gustking.P1.det_cb_default_tau50\endcsname{30}
\expandafter\def\csname cvd@g2.pd.xlsr_gustking.P1.det_cb_default_tau50\endcsname{300}
\expandafter\def\csname cv@g2.pd.xlsr_gustking.P1.det_cb_default_tau90\endcsname{0.48}
\expandafter\def\csname cvn@g2.pd.xlsr_gustking.P1.det_cb_default_tau90\endcsname{144}
\expandafter\def\csname cvd@g2.pd.xlsr_gustking.P1.det_cb_default_tau90\endcsname{300}
\expandafter\def\csname cv@g2.pd.xlsr_gustking.P1.det_spoof_asv_tau50\endcsname{0.58}
\expandafter\def\csname cvn@g2.pd.xlsr_gustking.P1.det_spoof_asv_tau50\endcsname{226}
\expandafter\def\csname cvd@g2.pd.xlsr_gustking.P1.det_spoof_asv_tau50\endcsname{390}
\expandafter\def\csname cv@g2.pd.xlsr_gustking.P1.det_spoof_asv_tau90\endcsname{0.92}
\expandafter\def\csname cvn@g2.pd.xlsr_gustking.P1.det_spoof_asv_tau90\endcsname{359}
\expandafter\def\csname cvd@g2.pd.xlsr_gustking.P1.det_spoof_asv_tau90\endcsname{390}
\expandafter\def\csname cv@g2.pd.xlsr_gustking.P1.eer_lib_vs_cb_default\endcsname{25.7\%}
\expandafter\def\csname cvd@g2.pd.xlsr_gustking.P1.eer_lib_vs_cb_default\endcsname{300+300}
\expandafter\def\csname cv@g2.pd.xlsr_gustking.P1.eer_test\endcsname{0.5\%}
\expandafter\def\csname cvd@g2.pd.xlsr_gustking.P1.eer_test\endcsname{390+390}
\expandafter\def\csname cv@g2.pd.xlsr_gustking.P1.fpr_bonafide_asv_tau50\endcsname{0}
\expandafter\def\csname cvn@g2.pd.xlsr_gustking.P1.fpr_bonafide_asv_tau50\endcsname{0}
\expandafter\def\csname cvd@g2.pd.xlsr_gustking.P1.fpr_bonafide_asv_tau50\endcsname{390}
\expandafter\def\csname cv@g2.pd.xlsr_gustking.P1.fpr_bonafide_asv_tau90\endcsname{0.0026}
\expandafter\def\csname cvn@g2.pd.xlsr_gustking.P1.fpr_bonafide_asv_tau90\endcsname{1}
\expandafter\def\csname cvd@g2.pd.xlsr_gustking.P1.fpr_bonafide_asv_tau90\endcsname{390}
\expandafter\def\csname cv@g2.pd.xlsr_gustking.P1.fpr_librispeech_tau50\endcsname{0}
\expandafter\def\csname cvn@g2.pd.xlsr_gustking.P1.fpr_librispeech_tau50\endcsname{0}
\expandafter\def\csname cvd@g2.pd.xlsr_gustking.P1.fpr_librispeech_tau50\endcsname{300}
\expandafter\def\csname cv@g2.pd.xlsr_gustking.P1.fpr_librispeech_tau90\endcsname{0.04}
\expandafter\def\csname cvn@g2.pd.xlsr_gustking.P1.fpr_librispeech_tau90\endcsname{12}
\expandafter\def\csname cvd@g2.pd.xlsr_gustking.P1.fpr_librispeech_tau90\endcsname{300}
\expandafter\def\csname cv@g2.pd.xlsr_gustking.P2.det_cb_default_tau50\endcsname{0.0867}
\expandafter\def\csname cvn@g2.pd.xlsr_gustking.P2.det_cb_default_tau50\endcsname{26}
\expandafter\def\csname cvd@g2.pd.xlsr_gustking.P2.det_cb_default_tau50\endcsname{300}
\expandafter\def\csname cv@g2.pd.xlsr_gustking.P2.det_cb_default_tau90\endcsname{0.46}
\expandafter\def\csname cvn@g2.pd.xlsr_gustking.P2.det_cb_default_tau90\endcsname{138}
\expandafter\def\csname cvd@g2.pd.xlsr_gustking.P2.det_cb_default_tau90\endcsname{300}
\expandafter\def\csname cv@g2.pd.xlsr_gustking.P2.det_spoof_asv_tau50\endcsname{0.61}
\expandafter\def\csname cvn@g2.pd.xlsr_gustking.P2.det_spoof_asv_tau50\endcsname{238}
\expandafter\def\csname cvd@g2.pd.xlsr_gustking.P2.det_spoof_asv_tau50\endcsname{390}
\expandafter\def\csname cv@g2.pd.xlsr_gustking.P2.det_spoof_asv_tau90\endcsname{0.895}
\expandafter\def\csname cvn@g2.pd.xlsr_gustking.P2.det_spoof_asv_tau90\endcsname{349}
\expandafter\def\csname cvd@g2.pd.xlsr_gustking.P2.det_spoof_asv_tau90\endcsname{390}
\expandafter\def\csname cv@g2.pd.xlsr_gustking.P2.eer_lib_vs_cb_default\endcsname{31.3\%}
\expandafter\def\csname cvd@g2.pd.xlsr_gustking.P2.eer_lib_vs_cb_default\endcsname{300+300}
\expandafter\def\csname cv@g2.pd.xlsr_gustking.P2.eer_test\endcsname{1.0\%}
\expandafter\def\csname cvd@g2.pd.xlsr_gustking.P2.eer_test\endcsname{390+390}
\expandafter\def\csname cv@g2.pd.xlsr_gustking.P2.fpr_bonafide_asv_tau50\endcsname{0}
\expandafter\def\csname cvn@g2.pd.xlsr_gustking.P2.fpr_bonafide_asv_tau50\endcsname{0}
\expandafter\def\csname cvd@g2.pd.xlsr_gustking.P2.fpr_bonafide_asv_tau50\endcsname{390}
\expandafter\def\csname cv@g2.pd.xlsr_gustking.P2.fpr_bonafide_asv_tau90\endcsname{0.0026}
\expandafter\def\csname cvn@g2.pd.xlsr_gustking.P2.fpr_bonafide_asv_tau90\endcsname{1}
\expandafter\def\csname cvd@g2.pd.xlsr_gustking.P2.fpr_bonafide_asv_tau90\endcsname{390}
\expandafter\def\csname cv@g2.pd.xlsr_gustking.P2.fpr_librispeech_tau50\endcsname{0.0033}
\expandafter\def\csname cvn@g2.pd.xlsr_gustking.P2.fpr_librispeech_tau50\endcsname{1}
\expandafter\def\csname cvd@g2.pd.xlsr_gustking.P2.fpr_librispeech_tau50\endcsname{300}
\expandafter\def\csname cv@g2.pd.xlsr_gustking.P2.fpr_librispeech_tau90\endcsname{0.123}
\expandafter\def\csname cvn@g2.pd.xlsr_gustking.P2.fpr_librispeech_tau90\endcsname{37}
\expandafter\def\csname cvd@g2.pd.xlsr_gustking.P2.fpr_librispeech_tau90\endcsname{300}
\expandafter\def\csname cv@g2.pd.xlsr_gustking.P3.det_cb_default_tau50\endcsname{0.0267}
\expandafter\def\csname cvn@g2.pd.xlsr_gustking.P3.det_cb_default_tau50\endcsname{8}
\expandafter\def\csname cvd@g2.pd.xlsr_gustking.P3.det_cb_default_tau50\endcsname{300}
\expandafter\def\csname cv@g2.pd.xlsr_gustking.P3.det_cb_default_tau90\endcsname{0.277}
\expandafter\def\csname cvn@g2.pd.xlsr_gustking.P3.det_cb_default_tau90\endcsname{83}
\expandafter\def\csname cvd@g2.pd.xlsr_gustking.P3.det_cb_default_tau90\endcsname{300}
\expandafter\def\csname cv@g2.pd.xlsr_gustking.P3.det_spoof_asv_tau50\endcsname{0.58}
\expandafter\def\csname cvn@g2.pd.xlsr_gustking.P3.det_spoof_asv_tau50\endcsname{226}
\expandafter\def\csname cvd@g2.pd.xlsr_gustking.P3.det_spoof_asv_tau50\endcsname{390}
\expandafter\def\csname cv@g2.pd.xlsr_gustking.P3.det_spoof_asv_tau90\endcsname{0.905}
\expandafter\def\csname cvn@g2.pd.xlsr_gustking.P3.det_spoof_asv_tau90\endcsname{353}
\expandafter\def\csname cvd@g2.pd.xlsr_gustking.P3.det_spoof_asv_tau90\endcsname{390}
\expandafter\def\csname cv@g2.pd.xlsr_gustking.P3.eer_lib_vs_cb_default\endcsname{30.3\%}
\expandafter\def\csname cvd@g2.pd.xlsr_gustking.P3.eer_lib_vs_cb_default\endcsname{300+300}
\expandafter\def\csname cv@g2.pd.xlsr_gustking.P3.eer_test\endcsname{0.5\%}
\expandafter\def\csname cvd@g2.pd.xlsr_gustking.P3.eer_test\endcsname{390+390}
\expandafter\def\csname cv@g2.pd.xlsr_gustking.P3.fpr_bonafide_asv_tau50\endcsname{0}
\expandafter\def\csname cvn@g2.pd.xlsr_gustking.P3.fpr_bonafide_asv_tau50\endcsname{0}
\expandafter\def\csname cvd@g2.pd.xlsr_gustking.P3.fpr_bonafide_asv_tau50\endcsname{390}
\expandafter\def\csname cv@g2.pd.xlsr_gustking.P3.fpr_bonafide_asv_tau90\endcsname{0.0026}
\expandafter\def\csname cvn@g2.pd.xlsr_gustking.P3.fpr_bonafide_asv_tau90\endcsname{1}
\expandafter\def\csname cvd@g2.pd.xlsr_gustking.P3.fpr_bonafide_asv_tau90\endcsname{390}
\expandafter\def\csname cv@g2.pd.xlsr_gustking.P3.fpr_librispeech_tau50\endcsname{0}
\expandafter\def\csname cvn@g2.pd.xlsr_gustking.P3.fpr_librispeech_tau50\endcsname{0}
\expandafter\def\csname cvd@g2.pd.xlsr_gustking.P3.fpr_librispeech_tau50\endcsname{300}
\expandafter\def\csname cv@g2.pd.xlsr_gustking.P3.fpr_librispeech_tau90\endcsname{0.0433}
\expandafter\def\csname cvn@g2.pd.xlsr_gustking.P3.fpr_librispeech_tau90\endcsname{13}
\expandafter\def\csname cvd@g2.pd.xlsr_gustking.P3.fpr_librispeech_tau90\endcsname{300}
\expandafter\def\csname cv@g2.pd.xlsr_gustking.P4a.det_cb_default_tau50\endcsname{0.02}
\expandafter\def\csname cvn@g2.pd.xlsr_gustking.P4a.det_cb_default_tau50\endcsname{6}
\expandafter\def\csname cvd@g2.pd.xlsr_gustking.P4a.det_cb_default_tau50\endcsname{300}
\expandafter\def\csname cv@g2.pd.xlsr_gustking.P4a.det_cb_default_tau90\endcsname{0.15}
\expandafter\def\csname cvn@g2.pd.xlsr_gustking.P4a.det_cb_default_tau90\endcsname{45}
\expandafter\def\csname cvd@g2.pd.xlsr_gustking.P4a.det_cb_default_tau90\endcsname{300}
\expandafter\def\csname cv@g2.pd.xlsr_gustking.P4a.det_spoof_asv_tau50\endcsname{0.618}
\expandafter\def\csname cvn@g2.pd.xlsr_gustking.P4a.det_spoof_asv_tau50\endcsname{241}
\expandafter\def\csname cvd@g2.pd.xlsr_gustking.P4a.det_spoof_asv_tau50\endcsname{390}
\expandafter\def\csname cv@g2.pd.xlsr_gustking.P4a.det_spoof_asv_tau90\endcsname{0.882}
\expandafter\def\csname cvn@g2.pd.xlsr_gustking.P4a.det_spoof_asv_tau90\endcsname{344}
\expandafter\def\csname cvd@g2.pd.xlsr_gustking.P4a.det_spoof_asv_tau90\endcsname{390}
\expandafter\def\csname cv@g2.pd.xlsr_gustking.P4a.eer_lib_vs_cb_default\endcsname{34.3\%}
\expandafter\def\csname cvd@g2.pd.xlsr_gustking.P4a.eer_lib_vs_cb_default\endcsname{300+300}
\expandafter\def\csname cv@g2.pd.xlsr_gustking.P4a.eer_test\endcsname{1.5\%}
\expandafter\def\csname cvd@g2.pd.xlsr_gustking.P4a.eer_test\endcsname{390+390}
\expandafter\def\csname cv@g2.pd.xlsr_gustking.P4a.fpr_bonafide_asv_tau50\endcsname{0}
\expandafter\def\csname cvn@g2.pd.xlsr_gustking.P4a.fpr_bonafide_asv_tau50\endcsname{0}
\expandafter\def\csname cvd@g2.pd.xlsr_gustking.P4a.fpr_bonafide_asv_tau50\endcsname{390}
\expandafter\def\csname cv@g2.pd.xlsr_gustking.P4a.fpr_bonafide_asv_tau90\endcsname{0}
\expandafter\def\csname cvn@g2.pd.xlsr_gustking.P4a.fpr_bonafide_asv_tau90\endcsname{0}
\expandafter\def\csname cvd@g2.pd.xlsr_gustking.P4a.fpr_bonafide_asv_tau90\endcsname{390}
\expandafter\def\csname cv@g2.pd.xlsr_gustking.P4a.fpr_librispeech_tau50\endcsname{0}
\expandafter\def\csname cvn@g2.pd.xlsr_gustking.P4a.fpr_librispeech_tau50\endcsname{0}
\expandafter\def\csname cvd@g2.pd.xlsr_gustking.P4a.fpr_librispeech_tau50\endcsname{300}
\expandafter\def\csname cv@g2.pd.xlsr_gustking.P4a.fpr_librispeech_tau90\endcsname{0.05}
\expandafter\def\csname cvn@g2.pd.xlsr_gustking.P4a.fpr_librispeech_tau90\endcsname{15}
\expandafter\def\csname cvd@g2.pd.xlsr_gustking.P4a.fpr_librispeech_tau90\endcsname{300}
\expandafter\def\csname cv@g2.pd.xlsr_gustking.clean.det_cb_default_tau50\endcsname{0.02}
\expandafter\def\csname cvn@g2.pd.xlsr_gustking.clean.det_cb_default_tau50\endcsname{6}
\expandafter\def\csname cvd@g2.pd.xlsr_gustking.clean.det_cb_default_tau50\endcsname{300}
\expandafter\def\csname cv@g2.pd.xlsr_gustking.clean.det_cb_default_tau90\endcsname{0.273}
\expandafter\def\csname cvn@g2.pd.xlsr_gustking.clean.det_cb_default_tau90\endcsname{82}
\expandafter\def\csname cvd@g2.pd.xlsr_gustking.clean.det_cb_default_tau90\endcsname{300}
\expandafter\def\csname cv@g2.pd.xlsr_gustking.clean.det_spoof_asv_tau50\endcsname{0.449}
\expandafter\def\csname cvn@g2.pd.xlsr_gustking.clean.det_spoof_asv_tau50\endcsname{175}
\expandafter\def\csname cvd@g2.pd.xlsr_gustking.clean.det_spoof_asv_tau50\endcsname{390}
\expandafter\def\csname cv@g2.pd.xlsr_gustking.clean.det_spoof_asv_tau90\endcsname{0.851}
\expandafter\def\csname cvn@g2.pd.xlsr_gustking.clean.det_spoof_asv_tau90\endcsname{332}
\expandafter\def\csname cvd@g2.pd.xlsr_gustking.clean.det_spoof_asv_tau90\endcsname{390}
\expandafter\def\csname cv@g2.pd.xlsr_gustking.clean.eer_lib_vs_cb_default\endcsname{29.7\%}
\expandafter\def\csname cvd@g2.pd.xlsr_gustking.clean.eer_lib_vs_cb_default\endcsname{300+300}
\expandafter\def\csname cv@g2.pd.xlsr_gustking.clean.eer_test\endcsname{0.3\%}
\expandafter\def\csname cvd@g2.pd.xlsr_gustking.clean.eer_test\endcsname{390+390}
\expandafter\def\csname cv@g2.pd.xlsr_gustking.clean.fpr_bonafide_asv_tau50\endcsname{0}
\expandafter\def\csname cvn@g2.pd.xlsr_gustking.clean.fpr_bonafide_asv_tau50\endcsname{0}
\expandafter\def\csname cvd@g2.pd.xlsr_gustking.clean.fpr_bonafide_asv_tau50\endcsname{390}
\expandafter\def\csname cv@g2.pd.xlsr_gustking.clean.fpr_bonafide_asv_tau90\endcsname{0}
\expandafter\def\csname cvn@g2.pd.xlsr_gustking.clean.fpr_bonafide_asv_tau90\endcsname{0}
\expandafter\def\csname cvd@g2.pd.xlsr_gustking.clean.fpr_bonafide_asv_tau90\endcsname{390}
\expandafter\def\csname cv@g2.pd.xlsr_gustking.clean.fpr_librispeech_tau50\endcsname{0}
\expandafter\def\csname cvn@g2.pd.xlsr_gustking.clean.fpr_librispeech_tau50\endcsname{0}
\expandafter\def\csname cvd@g2.pd.xlsr_gustking.clean.fpr_librispeech_tau50\endcsname{300}
\expandafter\def\csname cv@g2.pd.xlsr_gustking.clean.fpr_librispeech_tau90\endcsname{0.03}
\expandafter\def\csname cvn@g2.pd.xlsr_gustking.clean.fpr_librispeech_tau90\endcsname{9}
\expandafter\def\csname cvd@g2.pd.xlsr_gustking.clean.fpr_librispeech_tau90\endcsname{300}
\expandafter\def\csname cv@g2.pd.xlsr_gustking.eer_clean_test_eval\endcsname{0.3\%}
\expandafter\def\csname cvd@g2.pd.xlsr_gustking.eer_clean_test_eval\endcsname{390+390}
\expandafter\def\csname cv@g2.pd.xlsr_mamba.C0.det_cb_default_tau50\endcsname{0.02}
\expandafter\def\csname cvn@g2.pd.xlsr_mamba.C0.det_cb_default_tau50\endcsname{6}
\expandafter\def\csname cvd@g2.pd.xlsr_mamba.C0.det_cb_default_tau50\endcsname{300}
\expandafter\def\csname cv@g2.pd.xlsr_mamba.C0.det_cb_default_tau90\endcsname{0.46}
\expandafter\def\csname cvn@g2.pd.xlsr_mamba.C0.det_cb_default_tau90\endcsname{138}
\expandafter\def\csname cvd@g2.pd.xlsr_mamba.C0.det_cb_default_tau90\endcsname{300}
\expandafter\def\csname cv@g2.pd.xlsr_mamba.C0.det_spoof_asv_tau50\endcsname{0.769}
\expandafter\def\csname cvn@g2.pd.xlsr_mamba.C0.det_spoof_asv_tau50\endcsname{300}
\expandafter\def\csname cvd@g2.pd.xlsr_mamba.C0.det_spoof_asv_tau50\endcsname{390}
\expandafter\def\csname cv@g2.pd.xlsr_mamba.C0.det_spoof_asv_tau90\endcsname{0.974}
\expandafter\def\csname cvn@g2.pd.xlsr_mamba.C0.det_spoof_asv_tau90\endcsname{380}
\expandafter\def\csname cvd@g2.pd.xlsr_mamba.C0.det_spoof_asv_tau90\endcsname{390}
\expandafter\def\csname cv@g2.pd.xlsr_mamba.C0.eer_lib_vs_cb_default\endcsname{23.7\%}
\expandafter\def\csname cvd@g2.pd.xlsr_mamba.C0.eer_lib_vs_cb_default\endcsname{300+300}
\expandafter\def\csname cv@g2.pd.xlsr_mamba.C0.eer_test\endcsname{0.5\%}
\expandafter\def\csname cvd@g2.pd.xlsr_mamba.C0.eer_test\endcsname{390+390}
\expandafter\def\csname cv@g2.pd.xlsr_mamba.C0.fpr_bonafide_asv_tau50\endcsname{0}
\expandafter\def\csname cvn@g2.pd.xlsr_mamba.C0.fpr_bonafide_asv_tau50\endcsname{0}
\expandafter\def\csname cvd@g2.pd.xlsr_mamba.C0.fpr_bonafide_asv_tau50\endcsname{390}
\expandafter\def\csname cv@g2.pd.xlsr_mamba.C0.fpr_bonafide_asv_tau90\endcsname{0.0026}
\expandafter\def\csname cvn@g2.pd.xlsr_mamba.C0.fpr_bonafide_asv_tau90\endcsname{1}
\expandafter\def\csname cvd@g2.pd.xlsr_mamba.C0.fpr_bonafide_asv_tau90\endcsname{390}
\expandafter\def\csname cv@g2.pd.xlsr_mamba.C0.fpr_librispeech_tau50\endcsname{0.0167}
\expandafter\def\csname cvn@g2.pd.xlsr_mamba.C0.fpr_librispeech_tau50\endcsname{5}
\expandafter\def\csname cvd@g2.pd.xlsr_mamba.C0.fpr_librispeech_tau50\endcsname{300}
\expandafter\def\csname cv@g2.pd.xlsr_mamba.C0.fpr_librispeech_tau90\endcsname{0.0733}
\expandafter\def\csname cvn@g2.pd.xlsr_mamba.C0.fpr_librispeech_tau90\endcsname{22}
\expandafter\def\csname cvd@g2.pd.xlsr_mamba.C0.fpr_librispeech_tau90\endcsname{300}
\expandafter\def\csname cv@g2.pd.xlsr_mamba.P1.det_cb_default_tau50\endcsname{0.157}
\expandafter\def\csname cvn@g2.pd.xlsr_mamba.P1.det_cb_default_tau50\endcsname{47}
\expandafter\def\csname cvd@g2.pd.xlsr_mamba.P1.det_cb_default_tau50\endcsname{300}
\expandafter\def\csname cv@g2.pd.xlsr_mamba.P1.det_cb_default_tau90\endcsname{0.78}
\expandafter\def\csname cvn@g2.pd.xlsr_mamba.P1.det_cb_default_tau90\endcsname{234}
\expandafter\def\csname cvd@g2.pd.xlsr_mamba.P1.det_cb_default_tau90\endcsname{300}
\expandafter\def\csname cv@g2.pd.xlsr_mamba.P1.det_spoof_asv_tau50\endcsname{0.903}
\expandafter\def\csname cvn@g2.pd.xlsr_mamba.P1.det_spoof_asv_tau50\endcsname{352}
\expandafter\def\csname cvd@g2.pd.xlsr_mamba.P1.det_spoof_asv_tau50\endcsname{390}
\expandafter\def\csname cv@g2.pd.xlsr_mamba.P1.det_spoof_asv_tau90\endcsname{1}
\expandafter\def\csname cvn@g2.pd.xlsr_mamba.P1.det_spoof_asv_tau90\endcsname{390}
\expandafter\def\csname cvd@g2.pd.xlsr_mamba.P1.det_spoof_asv_tau90\endcsname{390}
\expandafter\def\csname cv@g2.pd.xlsr_mamba.P1.eer_lib_vs_cb_default\endcsname{29.3\%}
\expandafter\def\csname cvd@g2.pd.xlsr_mamba.P1.eer_lib_vs_cb_default\endcsname{300+300}
\expandafter\def\csname cv@g2.pd.xlsr_mamba.P1.eer_test\endcsname{0.5\%}
\expandafter\def\csname cvd@g2.pd.xlsr_mamba.P1.eer_test\endcsname{390+390}
\expandafter\def\csname cv@g2.pd.xlsr_mamba.P1.fpr_bonafide_asv_tau50\endcsname{0}
\expandafter\def\csname cvn@g2.pd.xlsr_mamba.P1.fpr_bonafide_asv_tau50\endcsname{0}
\expandafter\def\csname cvd@g2.pd.xlsr_mamba.P1.fpr_bonafide_asv_tau50\endcsname{390}
\expandafter\def\csname cv@g2.pd.xlsr_mamba.P1.fpr_bonafide_asv_tau90\endcsname{0.0051}
\expandafter\def\csname cvn@g2.pd.xlsr_mamba.P1.fpr_bonafide_asv_tau90\endcsname{2}
\expandafter\def\csname cvd@g2.pd.xlsr_mamba.P1.fpr_bonafide_asv_tau90\endcsname{390}
\expandafter\def\csname cv@g2.pd.xlsr_mamba.P1.fpr_librispeech_tau50\endcsname{0.07}
\expandafter\def\csname cvn@g2.pd.xlsr_mamba.P1.fpr_librispeech_tau50\endcsname{21}
\expandafter\def\csname cvd@g2.pd.xlsr_mamba.P1.fpr_librispeech_tau50\endcsname{300}
\expandafter\def\csname cv@g2.pd.xlsr_mamba.P1.fpr_librispeech_tau90\endcsname{0.377}
\expandafter\def\csname cvn@g2.pd.xlsr_mamba.P1.fpr_librispeech_tau90\endcsname{113}
\expandafter\def\csname cvd@g2.pd.xlsr_mamba.P1.fpr_librispeech_tau90\endcsname{300}
\expandafter\def\csname cv@g2.pd.xlsr_mamba.P2.det_cb_default_tau50\endcsname{0.123}
\expandafter\def\csname cvn@g2.pd.xlsr_mamba.P2.det_cb_default_tau50\endcsname{37}
\expandafter\def\csname cvd@g2.pd.xlsr_mamba.P2.det_cb_default_tau50\endcsname{300}
\expandafter\def\csname cv@g2.pd.xlsr_mamba.P2.det_cb_default_tau90\endcsname{0.75}
\expandafter\def\csname cvn@g2.pd.xlsr_mamba.P2.det_cb_default_tau90\endcsname{225}
\expandafter\def\csname cvd@g2.pd.xlsr_mamba.P2.det_cb_default_tau90\endcsname{300}
\expandafter\def\csname cv@g2.pd.xlsr_mamba.P2.det_spoof_asv_tau50\endcsname{0.869}
\expandafter\def\csname cvn@g2.pd.xlsr_mamba.P2.det_spoof_asv_tau50\endcsname{339}
\expandafter\def\csname cvd@g2.pd.xlsr_mamba.P2.det_spoof_asv_tau50\endcsname{390}
\expandafter\def\csname cv@g2.pd.xlsr_mamba.P2.det_spoof_asv_tau90\endcsname{0.995}
\expandafter\def\csname cvn@g2.pd.xlsr_mamba.P2.det_spoof_asv_tau90\endcsname{388}
\expandafter\def\csname cvd@g2.pd.xlsr_mamba.P2.det_spoof_asv_tau90\endcsname{390}
\expandafter\def\csname cv@g2.pd.xlsr_mamba.P2.eer_lib_vs_cb_default\endcsname{26.0\%}
\expandafter\def\csname cvd@g2.pd.xlsr_mamba.P2.eer_lib_vs_cb_default\endcsname{300+300}
\expandafter\def\csname cv@g2.pd.xlsr_mamba.P2.eer_test\endcsname{0.3\%}
\expandafter\def\csname cvd@g2.pd.xlsr_mamba.P2.eer_test\endcsname{390+390}
\expandafter\def\csname cv@g2.pd.xlsr_mamba.P2.fpr_bonafide_asv_tau50\endcsname{0}
\expandafter\def\csname cvn@g2.pd.xlsr_mamba.P2.fpr_bonafide_asv_tau50\endcsname{0}
\expandafter\def\csname cvd@g2.pd.xlsr_mamba.P2.fpr_bonafide_asv_tau50\endcsname{390}
\expandafter\def\csname cv@g2.pd.xlsr_mamba.P2.fpr_bonafide_asv_tau90\endcsname{0.0026}
\expandafter\def\csname cvn@g2.pd.xlsr_mamba.P2.fpr_bonafide_asv_tau90\endcsname{1}
\expandafter\def\csname cvd@g2.pd.xlsr_mamba.P2.fpr_bonafide_asv_tau90\endcsname{390}
\expandafter\def\csname cv@g2.pd.xlsr_mamba.P2.fpr_librispeech_tau50\endcsname{0.0433}
\expandafter\def\csname cvn@g2.pd.xlsr_mamba.P2.fpr_librispeech_tau50\endcsname{13}
\expandafter\def\csname cvd@g2.pd.xlsr_mamba.P2.fpr_librispeech_tau50\endcsname{300}
\expandafter\def\csname cv@g2.pd.xlsr_mamba.P2.fpr_librispeech_tau90\endcsname{0.267}
\expandafter\def\csname cvn@g2.pd.xlsr_mamba.P2.fpr_librispeech_tau90\endcsname{80}
\expandafter\def\csname cvd@g2.pd.xlsr_mamba.P2.fpr_librispeech_tau90\endcsname{300}
\expandafter\def\csname cv@g2.pd.xlsr_mamba.P3.det_cb_default_tau50\endcsname{0.137}
\expandafter\def\csname cvn@g2.pd.xlsr_mamba.P3.det_cb_default_tau50\endcsname{41}
\expandafter\def\csname cvd@g2.pd.xlsr_mamba.P3.det_cb_default_tau50\endcsname{300}
\expandafter\def\csname cv@g2.pd.xlsr_mamba.P3.det_cb_default_tau90\endcsname{0.757}
\expandafter\def\csname cvn@g2.pd.xlsr_mamba.P3.det_cb_default_tau90\endcsname{227}
\expandafter\def\csname cvd@g2.pd.xlsr_mamba.P3.det_cb_default_tau90\endcsname{300}
\expandafter\def\csname cv@g2.pd.xlsr_mamba.P3.det_spoof_asv_tau50\endcsname{0.89}
\expandafter\def\csname cvn@g2.pd.xlsr_mamba.P3.det_spoof_asv_tau50\endcsname{347}
\expandafter\def\csname cvd@g2.pd.xlsr_mamba.P3.det_spoof_asv_tau50\endcsname{390}
\expandafter\def\csname cv@g2.pd.xlsr_mamba.P3.det_spoof_asv_tau90\endcsname{0.995}
\expandafter\def\csname cvn@g2.pd.xlsr_mamba.P3.det_spoof_asv_tau90\endcsname{388}
\expandafter\def\csname cvd@g2.pd.xlsr_mamba.P3.det_spoof_asv_tau90\endcsname{390}
\expandafter\def\csname cv@g2.pd.xlsr_mamba.P3.eer_lib_vs_cb_default\endcsname{33.3\%}
\expandafter\def\csname cvd@g2.pd.xlsr_mamba.P3.eer_lib_vs_cb_default\endcsname{300+300}
\expandafter\def\csname cv@g2.pd.xlsr_mamba.P3.eer_test\endcsname{0.5\%}
\expandafter\def\csname cvd@g2.pd.xlsr_mamba.P3.eer_test\endcsname{390+390}
\expandafter\def\csname cv@g2.pd.xlsr_mamba.P3.fpr_bonafide_asv_tau50\endcsname{0}
\expandafter\def\csname cvn@g2.pd.xlsr_mamba.P3.fpr_bonafide_asv_tau50\endcsname{0}
\expandafter\def\csname cvd@g2.pd.xlsr_mamba.P3.fpr_bonafide_asv_tau50\endcsname{390}
\expandafter\def\csname cv@g2.pd.xlsr_mamba.P3.fpr_bonafide_asv_tau90\endcsname{0.0051}
\expandafter\def\csname cvn@g2.pd.xlsr_mamba.P3.fpr_bonafide_asv_tau90\endcsname{2}
\expandafter\def\csname cvd@g2.pd.xlsr_mamba.P3.fpr_bonafide_asv_tau90\endcsname{390}
\expandafter\def\csname cv@g2.pd.xlsr_mamba.P3.fpr_librispeech_tau50\endcsname{0.0767}
\expandafter\def\csname cvn@g2.pd.xlsr_mamba.P3.fpr_librispeech_tau50\endcsname{23}
\expandafter\def\csname cvd@g2.pd.xlsr_mamba.P3.fpr_librispeech_tau50\endcsname{300}
\expandafter\def\csname cv@g2.pd.xlsr_mamba.P3.fpr_librispeech_tau90\endcsname{0.423}
\expandafter\def\csname cvn@g2.pd.xlsr_mamba.P3.fpr_librispeech_tau90\endcsname{127}
\expandafter\def\csname cvd@g2.pd.xlsr_mamba.P3.fpr_librispeech_tau90\endcsname{300}
\expandafter\def\csname cv@g2.pd.xlsr_mamba.P4a.det_cb_default_tau50\endcsname{0.3}
\expandafter\def\csname cvn@g2.pd.xlsr_mamba.P4a.det_cb_default_tau50\endcsname{90}
\expandafter\def\csname cvd@g2.pd.xlsr_mamba.P4a.det_cb_default_tau50\endcsname{300}
\expandafter\def\csname cv@g2.pd.xlsr_mamba.P4a.det_cb_default_tau90\endcsname{0.87}
\expandafter\def\csname cvn@g2.pd.xlsr_mamba.P4a.det_cb_default_tau90\endcsname{261}
\expandafter\def\csname cvd@g2.pd.xlsr_mamba.P4a.det_cb_default_tau90\endcsname{300}
\expandafter\def\csname cv@g2.pd.xlsr_mamba.P4a.det_spoof_asv_tau50\endcsname{0.928}
\expandafter\def\csname cvn@g2.pd.xlsr_mamba.P4a.det_spoof_asv_tau50\endcsname{362}
\expandafter\def\csname cvd@g2.pd.xlsr_mamba.P4a.det_spoof_asv_tau50\endcsname{390}
\expandafter\def\csname cv@g2.pd.xlsr_mamba.P4a.det_spoof_asv_tau90\endcsname{0.997}
\expandafter\def\csname cvn@g2.pd.xlsr_mamba.P4a.det_spoof_asv_tau90\endcsname{389}
\expandafter\def\csname cvd@g2.pd.xlsr_mamba.P4a.det_spoof_asv_tau90\endcsname{390}
\expandafter\def\csname cv@g2.pd.xlsr_mamba.P4a.eer_lib_vs_cb_default\endcsname{40.3\%}
\expandafter\def\csname cvd@g2.pd.xlsr_mamba.P4a.eer_lib_vs_cb_default\endcsname{300+300}
\expandafter\def\csname cv@g2.pd.xlsr_mamba.P4a.eer_test\endcsname{0.8\%}
\expandafter\def\csname cvd@g2.pd.xlsr_mamba.P4a.eer_test\endcsname{390+390}
\expandafter\def\csname cv@g2.pd.xlsr_mamba.P4a.fpr_bonafide_asv_tau50\endcsname{0}
\expandafter\def\csname cvn@g2.pd.xlsr_mamba.P4a.fpr_bonafide_asv_tau50\endcsname{0}
\expandafter\def\csname cvd@g2.pd.xlsr_mamba.P4a.fpr_bonafide_asv_tau50\endcsname{390}
\expandafter\def\csname cv@g2.pd.xlsr_mamba.P4a.fpr_bonafide_asv_tau90\endcsname{0.0282}
\expandafter\def\csname cvn@g2.pd.xlsr_mamba.P4a.fpr_bonafide_asv_tau90\endcsname{11}
\expandafter\def\csname cvd@g2.pd.xlsr_mamba.P4a.fpr_bonafide_asv_tau90\endcsname{390}
\expandafter\def\csname cv@g2.pd.xlsr_mamba.P4a.fpr_librispeech_tau50\endcsname{0.237}
\expandafter\def\csname cvn@g2.pd.xlsr_mamba.P4a.fpr_librispeech_tau50\endcsname{71}
\expandafter\def\csname cvd@g2.pd.xlsr_mamba.P4a.fpr_librispeech_tau50\endcsname{300}
\expandafter\def\csname cv@g2.pd.xlsr_mamba.P4a.fpr_librispeech_tau90\endcsname{0.62}
\expandafter\def\csname cvn@g2.pd.xlsr_mamba.P4a.fpr_librispeech_tau90\endcsname{186}
\expandafter\def\csname cvd@g2.pd.xlsr_mamba.P4a.fpr_librispeech_tau90\endcsname{300}
\expandafter\def\csname cv@g2.pd.xlsr_mamba.clean.det_cb_default_tau50\endcsname{0.02}
\expandafter\def\csname cvn@g2.pd.xlsr_mamba.clean.det_cb_default_tau50\endcsname{6}
\expandafter\def\csname cvd@g2.pd.xlsr_mamba.clean.det_cb_default_tau50\endcsname{300}
\expandafter\def\csname cv@g2.pd.xlsr_mamba.clean.det_cb_default_tau90\endcsname{0.46}
\expandafter\def\csname cvn@g2.pd.xlsr_mamba.clean.det_cb_default_tau90\endcsname{138}
\expandafter\def\csname cvd@g2.pd.xlsr_mamba.clean.det_cb_default_tau90\endcsname{300}
\expandafter\def\csname cv@g2.pd.xlsr_mamba.clean.det_spoof_asv_tau50\endcsname{0.546}
\expandafter\def\csname cvn@g2.pd.xlsr_mamba.clean.det_spoof_asv_tau50\endcsname{213}
\expandafter\def\csname cvd@g2.pd.xlsr_mamba.clean.det_spoof_asv_tau50\endcsname{390}
\expandafter\def\csname cv@g2.pd.xlsr_mamba.clean.det_spoof_asv_tau90\endcsname{0.918}
\expandafter\def\csname cvn@g2.pd.xlsr_mamba.clean.det_spoof_asv_tau90\endcsname{358}
\expandafter\def\csname cvd@g2.pd.xlsr_mamba.clean.det_spoof_asv_tau90\endcsname{390}
\expandafter\def\csname cv@g2.pd.xlsr_mamba.clean.eer_lib_vs_cb_default\endcsname{23.7\%}
\expandafter\def\csname cvd@g2.pd.xlsr_mamba.clean.eer_lib_vs_cb_default\endcsname{300+300}
\expandafter\def\csname cv@g2.pd.xlsr_mamba.clean.eer_test\endcsname{0.3\%}
\expandafter\def\csname cvd@g2.pd.xlsr_mamba.clean.eer_test\endcsname{390+390}
\expandafter\def\csname cv@g2.pd.xlsr_mamba.clean.fpr_bonafide_asv_tau50\endcsname{0}
\expandafter\def\csname cvn@g2.pd.xlsr_mamba.clean.fpr_bonafide_asv_tau50\endcsname{0}
\expandafter\def\csname cvd@g2.pd.xlsr_mamba.clean.fpr_bonafide_asv_tau50\endcsname{390}
\expandafter\def\csname cv@g2.pd.xlsr_mamba.clean.fpr_bonafide_asv_tau90\endcsname{0}
\expandafter\def\csname cvn@g2.pd.xlsr_mamba.clean.fpr_bonafide_asv_tau90\endcsname{0}
\expandafter\def\csname cvd@g2.pd.xlsr_mamba.clean.fpr_bonafide_asv_tau90\endcsname{390}
\expandafter\def\csname cv@g2.pd.xlsr_mamba.clean.fpr_librispeech_tau50\endcsname{0.0167}
\expandafter\def\csname cvn@g2.pd.xlsr_mamba.clean.fpr_librispeech_tau50\endcsname{5}
\expandafter\def\csname cvd@g2.pd.xlsr_mamba.clean.fpr_librispeech_tau50\endcsname{300}
\expandafter\def\csname cv@g2.pd.xlsr_mamba.clean.fpr_librispeech_tau90\endcsname{0.0733}
\expandafter\def\csname cvn@g2.pd.xlsr_mamba.clean.fpr_librispeech_tau90\endcsname{22}
\expandafter\def\csname cvd@g2.pd.xlsr_mamba.clean.fpr_librispeech_tau90\endcsname{300}
\expandafter\def\csname cv@g2.pd.xlsr_mamba.eer_clean_test_eval\endcsname{0.3\%}
\expandafter\def\csname cvd@g2.pd.xlsr_mamba.eer_clean_test_eval\endcsname{390+390}
\expandafter\def\csname cv@g2.shift.audioseal_base.C0.tpr_mean_over_trims\endcsname{0.781}
\expandafter\def\csname cvd@g2.shift.audioseal_base.C0.tpr_mean_over_trims\endcsname{50}
\expandafter\def\csname cv@g2.shift.audioseal_base.C0.tpr_min_over_trims\endcsname{0.2}
\expandafter\def\csname cvn@g2.shift.audioseal_base.C0.tpr_min_over_trims\endcsname{10}
\expandafter\def\csname cvd@g2.shift.audioseal_base.C0.tpr_min_over_trims\endcsname{50}
\expandafter\def\csname cv@g2.shift.audioseal_base.P1+A.tpr_lag_comp\endcsname{0.2}
\expandafter\def\csname cvn@g2.shift.audioseal_base.P1+A.tpr_lag_comp\endcsname{10}
\expandafter\def\csname cvd@g2.shift.audioseal_base.P1+A.tpr_lag_comp\endcsname{50}
\expandafter\def\csname cv@g2.shift.audioseal_base.P1+A.tpr_trim0\endcsname{0}
\expandafter\def\csname cvn@g2.shift.audioseal_base.P1+A.tpr_trim0\endcsname{0}
\expandafter\def\csname cvd@g2.shift.audioseal_base.P1+A.tpr_trim0\endcsname{50}
\expandafter\def\csname cv@g2.shift.audioseal_base.P1.tpr_lag_comp\endcsname{0.86}
\expandafter\def\csname cvn@g2.shift.audioseal_base.P1.tpr_lag_comp\endcsname{43}
\expandafter\def\csname cvd@g2.shift.audioseal_base.P1.tpr_lag_comp\endcsname{50}
\expandafter\def\csname cv@g2.shift.audioseal_base.P1.tpr_trim0\endcsname{0.04}
\expandafter\def\csname cvn@g2.shift.audioseal_base.P1.tpr_trim0\endcsname{2}
\expandafter\def\csname cvd@g2.shift.audioseal_base.P1.tpr_trim0\endcsname{50}
\expandafter\def\csname cv@g2.shift.audioseal_base.P2+A.tpr_lag_comp\endcsname{0.04}
\expandafter\def\csname cvn@g2.shift.audioseal_base.P2+A.tpr_lag_comp\endcsname{2}
\expandafter\def\csname cvd@g2.shift.audioseal_base.P2+A.tpr_lag_comp\endcsname{50}
\expandafter\def\csname cv@g2.shift.audioseal_base.P2+A.tpr_trim0\endcsname{0}
\expandafter\def\csname cvn@g2.shift.audioseal_base.P2+A.tpr_trim0\endcsname{0}
\expandafter\def\csname cvd@g2.shift.audioseal_base.P2+A.tpr_trim0\endcsname{50}
\expandafter\def\csname cv@g2.shift.audioseal_base.P2.tpr_lag_comp\endcsname{0.48}
\expandafter\def\csname cvn@g2.shift.audioseal_base.P2.tpr_lag_comp\endcsname{24}
\expandafter\def\csname cvd@g2.shift.audioseal_base.P2.tpr_lag_comp\endcsname{50}
\expandafter\def\csname cv@g2.shift.audioseal_base.P2.tpr_trim0\endcsname{0.48}
\expandafter\def\csname cvn@g2.shift.audioseal_base.P2.tpr_trim0\endcsname{24}
\expandafter\def\csname cvd@g2.shift.audioseal_base.P2.tpr_trim0\endcsname{50}
\expandafter\def\csname cv@g2.shift.audioseal_base.P3+A.tpr_lag_comp\endcsname{0.1}
\expandafter\def\csname cvn@g2.shift.audioseal_base.P3+A.tpr_lag_comp\endcsname{5}
\expandafter\def\csname cvd@g2.shift.audioseal_base.P3+A.tpr_lag_comp\endcsname{50}
\expandafter\def\csname cv@g2.shift.audioseal_base.P3+A.tpr_trim0\endcsname{0}
\expandafter\def\csname cvn@g2.shift.audioseal_base.P3+A.tpr_trim0\endcsname{0}
\expandafter\def\csname cvd@g2.shift.audioseal_base.P3+A.tpr_trim0\endcsname{50}
\expandafter\def\csname cv@g2.shift.audioseal_base.P3.tpr_lag_comp\endcsname{0.86}
\expandafter\def\csname cvn@g2.shift.audioseal_base.P3.tpr_lag_comp\endcsname{43}
\expandafter\def\csname cvd@g2.shift.audioseal_base.P3.tpr_lag_comp\endcsname{50}
\expandafter\def\csname cv@g2.shift.audioseal_base.P3.tpr_trim0\endcsname{0.02}
\expandafter\def\csname cvn@g2.shift.audioseal_base.P3.tpr_trim0\endcsname{1}
\expandafter\def\csname cvd@g2.shift.audioseal_base.P3.tpr_trim0\endcsname{50}
\expandafter\def\csname cv@g2.shift.audioseal_base.P4a+A.tpr_lag_comp\endcsname{0}
\expandafter\def\csname cvn@g2.shift.audioseal_base.P4a+A.tpr_lag_comp\endcsname{0}
\expandafter\def\csname cvd@g2.shift.audioseal_base.P4a+A.tpr_lag_comp\endcsname{50}
\expandafter\def\csname cv@g2.shift.audioseal_base.P4a+A.tpr_trim0\endcsname{0}
\expandafter\def\csname cvn@g2.shift.audioseal_base.P4a+A.tpr_trim0\endcsname{0}
\expandafter\def\csname cvd@g2.shift.audioseal_base.P4a+A.tpr_trim0\endcsname{50}
\expandafter\def\csname cv@g2.shift.audioseal_base.P4a.tpr_lag_comp\endcsname{0.04}
\expandafter\def\csname cvn@g2.shift.audioseal_base.P4a.tpr_lag_comp\endcsname{2}
\expandafter\def\csname cvd@g2.shift.audioseal_base.P4a.tpr_lag_comp\endcsname{50}
\expandafter\def\csname cv@g2.shift.audioseal_base.P4a.tpr_trim0\endcsname{0}
\expandafter\def\csname cvn@g2.shift.audioseal_base.P4a.tpr_trim0\endcsname{0}
\expandafter\def\csname cvd@g2.shift.audioseal_base.P4a.tpr_trim0\endcsname{50}
\expandafter\def\csname cv@g2.shift.audioseal_streaming.C0.tpr_mean_over_trims\endcsname{0.95}
\expandafter\def\csname cvd@g2.shift.audioseal_streaming.C0.tpr_mean_over_trims\endcsname{50}
\expandafter\def\csname cv@g2.shift.audioseal_streaming.C0.tpr_min_over_trims\endcsname{0.3}
\expandafter\def\csname cvn@g2.shift.audioseal_streaming.C0.tpr_min_over_trims\endcsname{15}
\expandafter\def\csname cvd@g2.shift.audioseal_streaming.C0.tpr_min_over_trims\endcsname{50}
\expandafter\def\csname cv@g2.shift.audioseal_streaming.P1+A.tpr_lag_comp\endcsname{1}
\expandafter\def\csname cvn@g2.shift.audioseal_streaming.P1+A.tpr_lag_comp\endcsname{50}
\expandafter\def\csname cvd@g2.shift.audioseal_streaming.P1+A.tpr_lag_comp\endcsname{50}
\expandafter\def\csname cv@g2.shift.audioseal_streaming.P1+A.tpr_trim0\endcsname{0}
\expandafter\def\csname cvn@g2.shift.audioseal_streaming.P1+A.tpr_trim0\endcsname{0}
\expandafter\def\csname cvd@g2.shift.audioseal_streaming.P1+A.tpr_trim0\endcsname{50}
\expandafter\def\csname cv@g2.shift.audioseal_streaming.P1.tpr_lag_comp\endcsname{1}
\expandafter\def\csname cvn@g2.shift.audioseal_streaming.P1.tpr_lag_comp\endcsname{50}
\expandafter\def\csname cvd@g2.shift.audioseal_streaming.P1.tpr_lag_comp\endcsname{50}
\expandafter\def\csname cv@g2.shift.audioseal_streaming.P1.tpr_trim0\endcsname{0}
\expandafter\def\csname cvn@g2.shift.audioseal_streaming.P1.tpr_trim0\endcsname{0}
\expandafter\def\csname cvd@g2.shift.audioseal_streaming.P1.tpr_trim0\endcsname{50}
\expandafter\def\csname cv@g2.shift.audioseal_streaming.P2+A.tpr_lag_comp\endcsname{0.52}
\expandafter\def\csname cvn@g2.shift.audioseal_streaming.P2+A.tpr_lag_comp\endcsname{26}
\expandafter\def\csname cvd@g2.shift.audioseal_streaming.P2+A.tpr_lag_comp\endcsname{50}
\expandafter\def\csname cv@g2.shift.audioseal_streaming.P2+A.tpr_trim0\endcsname{0}
\expandafter\def\csname cvn@g2.shift.audioseal_streaming.P2+A.tpr_trim0\endcsname{0}
\expandafter\def\csname cvd@g2.shift.audioseal_streaming.P2+A.tpr_trim0\endcsname{50}
\expandafter\def\csname cv@g2.shift.audioseal_streaming.P2.tpr_lag_comp\endcsname{0.94}
\expandafter\def\csname cvn@g2.shift.audioseal_streaming.P2.tpr_lag_comp\endcsname{47}
\expandafter\def\csname cvd@g2.shift.audioseal_streaming.P2.tpr_lag_comp\endcsname{50}
\expandafter\def\csname cv@g2.shift.audioseal_streaming.P2.tpr_trim0\endcsname{0.94}
\expandafter\def\csname cvn@g2.shift.audioseal_streaming.P2.tpr_trim0\endcsname{47}
\expandafter\def\csname cvd@g2.shift.audioseal_streaming.P2.tpr_trim0\endcsname{50}
\expandafter\def\csname cv@g2.shift.audioseal_streaming.P3+A.tpr_lag_comp\endcsname{0}
\expandafter\def\csname cvn@g2.shift.audioseal_streaming.P3+A.tpr_lag_comp\endcsname{0}
\expandafter\def\csname cvd@g2.shift.audioseal_streaming.P3+A.tpr_lag_comp\endcsname{50}
\expandafter\def\csname cv@g2.shift.audioseal_streaming.P3+A.tpr_trim0\endcsname{0}
\expandafter\def\csname cvn@g2.shift.audioseal_streaming.P3+A.tpr_trim0\endcsname{0}
\expandafter\def\csname cvd@g2.shift.audioseal_streaming.P3+A.tpr_trim0\endcsname{50}
\expandafter\def\csname cv@g2.shift.audioseal_streaming.P3.tpr_lag_comp\endcsname{0}
\expandafter\def\csname cvn@g2.shift.audioseal_streaming.P3.tpr_lag_comp\endcsname{0}
\expandafter\def\csname cvd@g2.shift.audioseal_streaming.P3.tpr_lag_comp\endcsname{50}
\expandafter\def\csname cv@g2.shift.audioseal_streaming.P3.tpr_trim0\endcsname{0}
\expandafter\def\csname cvn@g2.shift.audioseal_streaming.P3.tpr_trim0\endcsname{0}
\expandafter\def\csname cvd@g2.shift.audioseal_streaming.P3.tpr_trim0\endcsname{50}
\expandafter\def\csname cv@g2.shift.audioseal_streaming.P4a+A.tpr_lag_comp\endcsname{0}
\expandafter\def\csname cvn@g2.shift.audioseal_streaming.P4a+A.tpr_lag_comp\endcsname{0}
\expandafter\def\csname cvd@g2.shift.audioseal_streaming.P4a+A.tpr_lag_comp\endcsname{50}
\expandafter\def\csname cv@g2.shift.audioseal_streaming.P4a+A.tpr_trim0\endcsname{0}
\expandafter\def\csname cvn@g2.shift.audioseal_streaming.P4a+A.tpr_trim0\endcsname{0}
\expandafter\def\csname cvd@g2.shift.audioseal_streaming.P4a+A.tpr_trim0\endcsname{50}
\expandafter\def\csname cv@g2.shift.audioseal_streaming.P4a.tpr_lag_comp\endcsname{0}
\expandafter\def\csname cvn@g2.shift.audioseal_streaming.P4a.tpr_lag_comp\endcsname{0}
\expandafter\def\csname cvd@g2.shift.audioseal_streaming.P4a.tpr_lag_comp\endcsname{50}
\expandafter\def\csname cv@g2.shift.audioseal_streaming.P4a.tpr_trim0\endcsname{0}
\expandafter\def\csname cvn@g2.shift.audioseal_streaming.P4a.tpr_trim0\endcsname{0}
\expandafter\def\csname cvd@g2.shift.audioseal_streaming.P4a.tpr_trim0\endcsname{50}
\expandafter\def\csname cv@g2.shift.aware.C0.tpr_mean_over_trims\endcsname{1}
\expandafter\def\csname cvd@g2.shift.aware.C0.tpr_mean_over_trims\endcsname{50}
\expandafter\def\csname cv@g2.shift.aware.C0.tpr_min_over_trims\endcsname{1}
\expandafter\def\csname cvn@g2.shift.aware.C0.tpr_min_over_trims\endcsname{50}
\expandafter\def\csname cvd@g2.shift.aware.C0.tpr_min_over_trims\endcsname{50}
\expandafter\def\csname cv@g2.shift.aware.P1+A.tpr_lag_comp\endcsname{0.92}
\expandafter\def\csname cvn@g2.shift.aware.P1+A.tpr_lag_comp\endcsname{46}
\expandafter\def\csname cvd@g2.shift.aware.P1+A.tpr_lag_comp\endcsname{50}
\expandafter\def\csname cv@g2.shift.aware.P1+A.tpr_trim0\endcsname{0.86}
\expandafter\def\csname cvn@g2.shift.aware.P1+A.tpr_trim0\endcsname{43}
\expandafter\def\csname cvd@g2.shift.aware.P1+A.tpr_trim0\endcsname{50}
\expandafter\def\csname cv@g2.shift.aware.P1.tpr_lag_comp\endcsname{0.84}
\expandafter\def\csname cvn@g2.shift.aware.P1.tpr_lag_comp\endcsname{42}
\expandafter\def\csname cvd@g2.shift.aware.P1.tpr_lag_comp\endcsname{50}
\expandafter\def\csname cv@g2.shift.aware.P1.tpr_trim0\endcsname{0.78}
\expandafter\def\csname cvn@g2.shift.aware.P1.tpr_trim0\endcsname{39}
\expandafter\def\csname cvd@g2.shift.aware.P1.tpr_trim0\endcsname{50}
\expandafter\def\csname cv@g2.shift.aware.P2+A.tpr_lag_comp\endcsname{0.76}
\expandafter\def\csname cvn@g2.shift.aware.P2+A.tpr_lag_comp\endcsname{38}
\expandafter\def\csname cvd@g2.shift.aware.P2+A.tpr_lag_comp\endcsname{50}
\expandafter\def\csname cv@g2.shift.aware.P2+A.tpr_trim0\endcsname{0.68}
\expandafter\def\csname cvn@g2.shift.aware.P2+A.tpr_trim0\endcsname{34}
\expandafter\def\csname cvd@g2.shift.aware.P2+A.tpr_trim0\endcsname{50}
\expandafter\def\csname cv@g2.shift.aware.P2.tpr_lag_comp\endcsname{0.82}
\expandafter\def\csname cvn@g2.shift.aware.P2.tpr_lag_comp\endcsname{41}
\expandafter\def\csname cvd@g2.shift.aware.P2.tpr_lag_comp\endcsname{50}
\expandafter\def\csname cv@g2.shift.aware.P2.tpr_trim0\endcsname{0.82}
\expandafter\def\csname cvn@g2.shift.aware.P2.tpr_trim0\endcsname{41}
\expandafter\def\csname cvd@g2.shift.aware.P2.tpr_trim0\endcsname{50}
\expandafter\def\csname cv@g2.shift.aware.P3+A.tpr_lag_comp\endcsname{0.84}
\expandafter\def\csname cvn@g2.shift.aware.P3+A.tpr_lag_comp\endcsname{42}
\expandafter\def\csname cvd@g2.shift.aware.P3+A.tpr_lag_comp\endcsname{50}
\expandafter\def\csname cv@g2.shift.aware.P3+A.tpr_trim0\endcsname{0.78}
\expandafter\def\csname cvn@g2.shift.aware.P3+A.tpr_trim0\endcsname{39}
\expandafter\def\csname cvd@g2.shift.aware.P3+A.tpr_trim0\endcsname{50}
\expandafter\def\csname cv@g2.shift.aware.P3.tpr_lag_comp\endcsname{0.8}
\expandafter\def\csname cvn@g2.shift.aware.P3.tpr_lag_comp\endcsname{40}
\expandafter\def\csname cvd@g2.shift.aware.P3.tpr_lag_comp\endcsname{50}
\expandafter\def\csname cv@g2.shift.aware.P3.tpr_trim0\endcsname{0.78}
\expandafter\def\csname cvn@g2.shift.aware.P3.tpr_trim0\endcsname{39}
\expandafter\def\csname cvd@g2.shift.aware.P3.tpr_trim0\endcsname{50}
\expandafter\def\csname cv@g2.shift.aware.P4a+A.tpr_lag_comp\endcsname{0.32}
\expandafter\def\csname cvn@g2.shift.aware.P4a+A.tpr_lag_comp\endcsname{16}
\expandafter\def\csname cvd@g2.shift.aware.P4a+A.tpr_lag_comp\endcsname{50}
\expandafter\def\csname cv@g2.shift.aware.P4a+A.tpr_trim0\endcsname{0.32}
\expandafter\def\csname cvn@g2.shift.aware.P4a+A.tpr_trim0\endcsname{16}
\expandafter\def\csname cvd@g2.shift.aware.P4a+A.tpr_trim0\endcsname{50}
\expandafter\def\csname cv@g2.shift.aware.P4a.tpr_lag_comp\endcsname{0.28}
\expandafter\def\csname cvn@g2.shift.aware.P4a.tpr_lag_comp\endcsname{14}
\expandafter\def\csname cvd@g2.shift.aware.P4a.tpr_lag_comp\endcsname{50}
\expandafter\def\csname cv@g2.shift.aware.P4a.tpr_trim0\endcsname{0.28}
\expandafter\def\csname cvn@g2.shift.aware.P4a.tpr_trim0\endcsname{14}
\expandafter\def\csname cvd@g2.shift.aware.P4a.tpr_trim0\endcsname{50}
\expandafter\def\csname cv@g2.shift.craw.C0.tpr_mean_over_trims\endcsname{1}
\expandafter\def\csname cvd@g2.shift.craw.C0.tpr_mean_over_trims\endcsname{50}
\expandafter\def\csname cv@g2.shift.craw.C0.tpr_min_over_trims\endcsname{1}
\expandafter\def\csname cvn@g2.shift.craw.C0.tpr_min_over_trims\endcsname{50}
\expandafter\def\csname cvd@g2.shift.craw.C0.tpr_min_over_trims\endcsname{50}
\expandafter\def\csname cv@g2.shift.craw.P1+A.tpr_lag_comp\endcsname{1}
\expandafter\def\csname cvn@g2.shift.craw.P1+A.tpr_lag_comp\endcsname{50}
\expandafter\def\csname cvd@g2.shift.craw.P1+A.tpr_lag_comp\endcsname{50}
\expandafter\def\csname cv@g2.shift.craw.P1+A.tpr_trim0\endcsname{1}
\expandafter\def\csname cvn@g2.shift.craw.P1+A.tpr_trim0\endcsname{50}
\expandafter\def\csname cvd@g2.shift.craw.P1+A.tpr_trim0\endcsname{50}
\expandafter\def\csname cv@g2.shift.craw.P1.tpr_lag_comp\endcsname{1}
\expandafter\def\csname cvn@g2.shift.craw.P1.tpr_lag_comp\endcsname{50}
\expandafter\def\csname cvd@g2.shift.craw.P1.tpr_lag_comp\endcsname{50}
\expandafter\def\csname cv@g2.shift.craw.P1.tpr_trim0\endcsname{1}
\expandafter\def\csname cvn@g2.shift.craw.P1.tpr_trim0\endcsname{50}
\expandafter\def\csname cvd@g2.shift.craw.P1.tpr_trim0\endcsname{50}
\expandafter\def\csname cv@g2.shift.craw.P2+A.tpr_lag_comp\endcsname{1}
\expandafter\def\csname cvn@g2.shift.craw.P2+A.tpr_lag_comp\endcsname{50}
\expandafter\def\csname cvd@g2.shift.craw.P2+A.tpr_lag_comp\endcsname{50}
\expandafter\def\csname cv@g2.shift.craw.P2+A.tpr_trim0\endcsname{1}
\expandafter\def\csname cvn@g2.shift.craw.P2+A.tpr_trim0\endcsname{50}
\expandafter\def\csname cvd@g2.shift.craw.P2+A.tpr_trim0\endcsname{50}
\expandafter\def\csname cv@g2.shift.craw.P2.tpr_lag_comp\endcsname{1}
\expandafter\def\csname cvn@g2.shift.craw.P2.tpr_lag_comp\endcsname{50}
\expandafter\def\csname cvd@g2.shift.craw.P2.tpr_lag_comp\endcsname{50}
\expandafter\def\csname cv@g2.shift.craw.P2.tpr_trim0\endcsname{1}
\expandafter\def\csname cvn@g2.shift.craw.P2.tpr_trim0\endcsname{50}
\expandafter\def\csname cvd@g2.shift.craw.P2.tpr_trim0\endcsname{50}
\expandafter\def\csname cv@g2.shift.craw.P3+A.tpr_lag_comp\endcsname{1}
\expandafter\def\csname cvn@g2.shift.craw.P3+A.tpr_lag_comp\endcsname{50}
\expandafter\def\csname cvd@g2.shift.craw.P3+A.tpr_lag_comp\endcsname{50}
\expandafter\def\csname cv@g2.shift.craw.P3+A.tpr_trim0\endcsname{1}
\expandafter\def\csname cvn@g2.shift.craw.P3+A.tpr_trim0\endcsname{50}
\expandafter\def\csname cvd@g2.shift.craw.P3+A.tpr_trim0\endcsname{50}
\expandafter\def\csname cv@g2.shift.craw.P3.tpr_lag_comp\endcsname{1}
\expandafter\def\csname cvn@g2.shift.craw.P3.tpr_lag_comp\endcsname{50}
\expandafter\def\csname cvd@g2.shift.craw.P3.tpr_lag_comp\endcsname{50}
\expandafter\def\csname cv@g2.shift.craw.P3.tpr_trim0\endcsname{1}
\expandafter\def\csname cvn@g2.shift.craw.P3.tpr_trim0\endcsname{50}
\expandafter\def\csname cvd@g2.shift.craw.P3.tpr_trim0\endcsname{50}
\expandafter\def\csname cv@g2.shift.craw.P4a+A.tpr_lag_comp\endcsname{0.98}
\expandafter\def\csname cvn@g2.shift.craw.P4a+A.tpr_lag_comp\endcsname{49}
\expandafter\def\csname cvd@g2.shift.craw.P4a+A.tpr_lag_comp\endcsname{50}
\expandafter\def\csname cv@g2.shift.craw.P4a+A.tpr_trim0\endcsname{1}
\expandafter\def\csname cvn@g2.shift.craw.P4a+A.tpr_trim0\endcsname{50}
\expandafter\def\csname cvd@g2.shift.craw.P4a+A.tpr_trim0\endcsname{50}
\expandafter\def\csname cv@g2.shift.craw.P4a.tpr_lag_comp\endcsname{0.98}
\expandafter\def\csname cvn@g2.shift.craw.P4a.tpr_lag_comp\endcsname{49}
\expandafter\def\csname cvd@g2.shift.craw.P4a.tpr_lag_comp\endcsname{50}
\expandafter\def\csname cv@g2.shift.craw.P4a.tpr_trim0\endcsname{0.98}
\expandafter\def\csname cvn@g2.shift.craw.P4a.tpr_trim0\endcsname{49}
\expandafter\def\csname cvd@g2.shift.craw.P4a.tpr_trim0\endcsname{50}
\expandafter\def\csname cv@g2.shift.perth.C0.tpr_mean_over_trims\endcsname{1}
\expandafter\def\csname cvd@g2.shift.perth.C0.tpr_mean_over_trims\endcsname{50}
\expandafter\def\csname cv@g2.shift.perth.C0.tpr_min_over_trims\endcsname{1}
\expandafter\def\csname cvn@g2.shift.perth.C0.tpr_min_over_trims\endcsname{50}
\expandafter\def\csname cvd@g2.shift.perth.C0.tpr_min_over_trims\endcsname{50}
\expandafter\def\csname cv@g2.shift.perth.P1+A.tpr_lag_comp\endcsname{0.92}
\expandafter\def\csname cvn@g2.shift.perth.P1+A.tpr_lag_comp\endcsname{46}
\expandafter\def\csname cvd@g2.shift.perth.P1+A.tpr_lag_comp\endcsname{50}
\expandafter\def\csname cv@g2.shift.perth.P1+A.tpr_trim0\endcsname{0.92}
\expandafter\def\csname cvn@g2.shift.perth.P1+A.tpr_trim0\endcsname{46}
\expandafter\def\csname cvd@g2.shift.perth.P1+A.tpr_trim0\endcsname{50}
\expandafter\def\csname cv@g2.shift.perth.P1.tpr_lag_comp\endcsname{1}
\expandafter\def\csname cvn@g2.shift.perth.P1.tpr_lag_comp\endcsname{50}
\expandafter\def\csname cvd@g2.shift.perth.P1.tpr_lag_comp\endcsname{50}
\expandafter\def\csname cv@g2.shift.perth.P1.tpr_trim0\endcsname{1}
\expandafter\def\csname cvn@g2.shift.perth.P1.tpr_trim0\endcsname{50}
\expandafter\def\csname cvd@g2.shift.perth.P1.tpr_trim0\endcsname{50}
\expandafter\def\csname cv@g2.shift.perth.P2+A.tpr_lag_comp\endcsname{0.88}
\expandafter\def\csname cvn@g2.shift.perth.P2+A.tpr_lag_comp\endcsname{44}
\expandafter\def\csname cvd@g2.shift.perth.P2+A.tpr_lag_comp\endcsname{50}
\expandafter\def\csname cv@g2.shift.perth.P2+A.tpr_trim0\endcsname{0.88}
\expandafter\def\csname cvn@g2.shift.perth.P2+A.tpr_trim0\endcsname{44}
\expandafter\def\csname cvd@g2.shift.perth.P2+A.tpr_trim0\endcsname{50}
\expandafter\def\csname cv@g2.shift.perth.P2.tpr_lag_comp\endcsname{0.96}
\expandafter\def\csname cvn@g2.shift.perth.P2.tpr_lag_comp\endcsname{48}
\expandafter\def\csname cvd@g2.shift.perth.P2.tpr_lag_comp\endcsname{50}
\expandafter\def\csname cv@g2.shift.perth.P2.tpr_trim0\endcsname{0.96}
\expandafter\def\csname cvn@g2.shift.perth.P2.tpr_trim0\endcsname{48}
\expandafter\def\csname cvd@g2.shift.perth.P2.tpr_trim0\endcsname{50}
\expandafter\def\csname cv@g2.shift.perth.P3+A.tpr_lag_comp\endcsname{0.48}
\expandafter\def\csname cvn@g2.shift.perth.P3+A.tpr_lag_comp\endcsname{24}
\expandafter\def\csname cvd@g2.shift.perth.P3+A.tpr_lag_comp\endcsname{50}
\expandafter\def\csname cv@g2.shift.perth.P3+A.tpr_trim0\endcsname{0.46}
\expandafter\def\csname cvn@g2.shift.perth.P3+A.tpr_trim0\endcsname{23}
\expandafter\def\csname cvd@g2.shift.perth.P3+A.tpr_trim0\endcsname{50}
\expandafter\def\csname cv@g2.shift.perth.P3.tpr_lag_comp\endcsname{0.84}
\expandafter\def\csname cvn@g2.shift.perth.P3.tpr_lag_comp\endcsname{42}
\expandafter\def\csname cvd@g2.shift.perth.P3.tpr_lag_comp\endcsname{50}
\expandafter\def\csname cv@g2.shift.perth.P3.tpr_trim0\endcsname{0.84}
\expandafter\def\csname cvn@g2.shift.perth.P3.tpr_trim0\endcsname{42}
\expandafter\def\csname cvd@g2.shift.perth.P3.tpr_trim0\endcsname{50}
\expandafter\def\csname cv@g2.shift.perth.P4a+A.tpr_lag_comp\endcsname{0.14}
\expandafter\def\csname cvn@g2.shift.perth.P4a+A.tpr_lag_comp\endcsname{7}
\expandafter\def\csname cvd@g2.shift.perth.P4a+A.tpr_lag_comp\endcsname{50}
\expandafter\def\csname cv@g2.shift.perth.P4a+A.tpr_trim0\endcsname{0.16}
\expandafter\def\csname cvn@g2.shift.perth.P4a+A.tpr_trim0\endcsname{8}
\expandafter\def\csname cvd@g2.shift.perth.P4a+A.tpr_trim0\endcsname{50}
\expandafter\def\csname cv@g2.shift.perth.P4a.tpr_lag_comp\endcsname{0.38}
\expandafter\def\csname cvn@g2.shift.perth.P4a.tpr_lag_comp\endcsname{19}
\expandafter\def\csname cvd@g2.shift.perth.P4a.tpr_lag_comp\endcsname{50}
\expandafter\def\csname cv@g2.shift.perth.P4a.tpr_trim0\endcsname{0.36}
\expandafter\def\csname cvn@g2.shift.perth.P4a.tpr_trim0\endcsname{18}
\expandafter\def\csname cvd@g2.shift.perth.P4a.tpr_trim0\endcsname{50}
\expandafter\def\csname cv@g2.shift.timbre.C0.tpr_mean_over_trims\endcsname{1}
\expandafter\def\csname cvd@g2.shift.timbre.C0.tpr_mean_over_trims\endcsname{50}
\expandafter\def\csname cv@g2.shift.timbre.C0.tpr_min_over_trims\endcsname{1}
\expandafter\def\csname cvn@g2.shift.timbre.C0.tpr_min_over_trims\endcsname{50}
\expandafter\def\csname cvd@g2.shift.timbre.C0.tpr_min_over_trims\endcsname{50}
\expandafter\def\csname cv@g2.shift.timbre.P1+A.tpr_lag_comp\endcsname{0.92}
\expandafter\def\csname cvn@g2.shift.timbre.P1+A.tpr_lag_comp\endcsname{46}
\expandafter\def\csname cvd@g2.shift.timbre.P1+A.tpr_lag_comp\endcsname{50}
\expandafter\def\csname cv@g2.shift.timbre.P1+A.tpr_trim0\endcsname{0.92}
\expandafter\def\csname cvn@g2.shift.timbre.P1+A.tpr_trim0\endcsname{46}
\expandafter\def\csname cvd@g2.shift.timbre.P1+A.tpr_trim0\endcsname{50}
\expandafter\def\csname cv@g2.shift.timbre.P1.tpr_lag_comp\endcsname{1}
\expandafter\def\csname cvn@g2.shift.timbre.P1.tpr_lag_comp\endcsname{50}
\expandafter\def\csname cvd@g2.shift.timbre.P1.tpr_lag_comp\endcsname{50}
\expandafter\def\csname cv@g2.shift.timbre.P1.tpr_trim0\endcsname{1}
\expandafter\def\csname cvn@g2.shift.timbre.P1.tpr_trim0\endcsname{50}
\expandafter\def\csname cvd@g2.shift.timbre.P1.tpr_trim0\endcsname{50}
\expandafter\def\csname cv@g2.shift.timbre.P2+A.tpr_lag_comp\endcsname{0.84}
\expandafter\def\csname cvn@g2.shift.timbre.P2+A.tpr_lag_comp\endcsname{42}
\expandafter\def\csname cvd@g2.shift.timbre.P2+A.tpr_lag_comp\endcsname{50}
\expandafter\def\csname cv@g2.shift.timbre.P2+A.tpr_trim0\endcsname{0.86}
\expandafter\def\csname cvn@g2.shift.timbre.P2+A.tpr_trim0\endcsname{43}
\expandafter\def\csname cvd@g2.shift.timbre.P2+A.tpr_trim0\endcsname{50}
\expandafter\def\csname cv@g2.shift.timbre.P2.tpr_lag_comp\endcsname{0.86}
\expandafter\def\csname cvn@g2.shift.timbre.P2.tpr_lag_comp\endcsname{43}
\expandafter\def\csname cvd@g2.shift.timbre.P2.tpr_lag_comp\endcsname{50}
\expandafter\def\csname cv@g2.shift.timbre.P2.tpr_trim0\endcsname{0.86}
\expandafter\def\csname cvn@g2.shift.timbre.P2.tpr_trim0\endcsname{43}
\expandafter\def\csname cvd@g2.shift.timbre.P2.tpr_trim0\endcsname{50}
\expandafter\def\csname cv@g2.shift.timbre.P3+A.tpr_lag_comp\endcsname{0.34}
\expandafter\def\csname cvn@g2.shift.timbre.P3+A.tpr_lag_comp\endcsname{17}
\expandafter\def\csname cvd@g2.shift.timbre.P3+A.tpr_lag_comp\endcsname{50}
\expandafter\def\csname cv@g2.shift.timbre.P3+A.tpr_trim0\endcsname{0.34}
\expandafter\def\csname cvn@g2.shift.timbre.P3+A.tpr_trim0\endcsname{17}
\expandafter\def\csname cvd@g2.shift.timbre.P3+A.tpr_trim0\endcsname{50}
\expandafter\def\csname cv@g2.shift.timbre.P3.tpr_lag_comp\endcsname{0.38}
\expandafter\def\csname cvn@g2.shift.timbre.P3.tpr_lag_comp\endcsname{19}
\expandafter\def\csname cvd@g2.shift.timbre.P3.tpr_lag_comp\endcsname{50}
\expandafter\def\csname cv@g2.shift.timbre.P3.tpr_trim0\endcsname{0.38}
\expandafter\def\csname cvn@g2.shift.timbre.P3.tpr_trim0\endcsname{19}
\expandafter\def\csname cvd@g2.shift.timbre.P3.tpr_trim0\endcsname{50}
\expandafter\def\csname cv@g2.shift.timbre.P4a+A.tpr_lag_comp\endcsname{0.08}
\expandafter\def\csname cvn@g2.shift.timbre.P4a+A.tpr_lag_comp\endcsname{4}
\expandafter\def\csname cvd@g2.shift.timbre.P4a+A.tpr_lag_comp\endcsname{50}
\expandafter\def\csname cv@g2.shift.timbre.P4a+A.tpr_trim0\endcsname{0.08}
\expandafter\def\csname cvn@g2.shift.timbre.P4a+A.tpr_trim0\endcsname{4}
\expandafter\def\csname cvd@g2.shift.timbre.P4a+A.tpr_trim0\endcsname{50}
\expandafter\def\csname cv@g2.shift.timbre.P4a.tpr_lag_comp\endcsname{0.12}
\expandafter\def\csname cvn@g2.shift.timbre.P4a.tpr_lag_comp\endcsname{6}
\expandafter\def\csname cvd@g2.shift.timbre.P4a.tpr_lag_comp\endcsname{50}
\expandafter\def\csname cv@g2.shift.timbre.P4a.tpr_trim0\endcsname{0.12}
\expandafter\def\csname cvn@g2.shift.timbre.P4a.tpr_trim0\endcsname{6}
\expandafter\def\csname cvd@g2.shift.timbre.P4a.tpr_trim0\endcsname{50}
\expandafter\def\csname cv@g2b.SO.final.wavmark.tpr\endcsname{0}
\expandafter\def\csname cvn@g2b.SO.final.wavmark.tpr\endcsname{0}
\expandafter\def\csname cvd@g2b.SO.final.wavmark.tpr\endcsname{300}
\expandafter\def\csname cv@g2lead.so_quality|P3|appraisal_median\endcsname{3.25}
\expandafter\def\csname cvlo@g2lead.so_quality|P3|appraisal_median\endcsname{3.08}
\expandafter\def\csname cvhi@g2lead.so_quality|P3|appraisal_median\endcsname{3.33}
\expandafter\def\csname cvd@g2lead.so_quality|P3|appraisal_median\endcsname{300}
\expandafter\def\csname cv@g2lead.so_quality|P3|calibration_median\endcsname{3.35}
\expandafter\def\csname cvd@g2lead.so_quality|P3|calibration_median\endcsname{20}
\expandafter\def\csname cv@g2lead.so_quality|P4a|appraisal_median\endcsname{2.83}
\expandafter\def\csname cvlo@g2lead.so_quality|P4a|appraisal_median\endcsname{2.76}
\expandafter\def\csname cvhi@g2lead.so_quality|P4a|appraisal_median\endcsname{2.93}
\expandafter\def\csname cvd@g2lead.so_quality|P4a|appraisal_median\endcsname{300}
\expandafter\def\csname cv@g2lead.so_quality|chain_minus_P3|median_diff\endcsname{0.0961}
\expandafter\def\csname cvlo@g2lead.so_quality|chain_minus_P3|median_diff\endcsname{0.0141}
\expandafter\def\csname cvhi@g2lead.so_quality|chain_minus_P3|median_diff\endcsname{0.177}
\expandafter\def\csname cvd@g2lead.so_quality|chain_minus_P3|median_diff\endcsname{300}
\expandafter\def\csname cv@g2lead.so_quality|chain_minus_P4a|median_diff\endcsname{0.434}
\expandafter\def\csname cvlo@g2lead.so_quality|chain_minus_P4a|median_diff\endcsname{0.386}
\expandafter\def\csname cvhi@g2lead.so_quality|chain_minus_P4a|median_diff\endcsname{0.541}
\expandafter\def\csname cvd@g2lead.so_quality|chain_minus_P4a|median_diff\endcsname{300}
\expandafter\def\csname cv@g2lead.so_quality|chain|calibration_median\endcsname{3.43}
\expandafter\def\csname cvd@g2lead.so_quality|chain|calibration_median\endcsname{20}
\expandafter\def\csname cv@g2t.payload_tie|craw|EVS_CA132|calibration_negatives_exact\endcsname{5}
\expandafter\def\csname cvn@g2t.payload_tie|craw|EVS_CA132|calibration_negatives_exact\endcsname{5}
\expandafter\def\csname cvd@g2t.payload_tie|craw|EVS_CA132|calibration_negatives_exact\endcsname{5{,}567}
\expandafter\def\csname cv@g2t.payload_tie|craw|EVS_IO1265|calibration_negatives_exact\endcsname{7}
\expandafter\def\csname cvn@g2t.payload_tie|craw|EVS_IO1265|calibration_negatives_exact\endcsname{7}
\expandafter\def\csname cvd@g2t.payload_tie|craw|EVS_IO1265|calibration_negatives_exact\endcsname{5{,}567}
\expandafter\def\csname cv@g2t.payload_tie|craw|EVS_SWB132|calibration_negatives_exact\endcsname{10}
\expandafter\def\csname cvn@g2t.payload_tie|craw|EVS_SWB132|calibration_negatives_exact\endcsname{10}
\expandafter\def\csname cvd@g2t.payload_tie|craw|EVS_SWB132|calibration_negatives_exact\endcsname{5{,}567}
\expandafter\def\csname cv@g2t.payload_tie|craw|G729_rand3|calibration_negatives_exact\endcsname{5}
\expandafter\def\csname cvn@g2t.payload_tie|craw|G729_rand3|calibration_negatives_exact\endcsname{5}
\expandafter\def\csname cvd@g2t.payload_tie|craw|G729_rand3|calibration_negatives_exact\endcsname{5{,}567}
\expandafter\def\csname cv@g2t.payload_tie|craw|G729|calibration_negatives_exact\endcsname{6}
\expandafter\def\csname cvn@g2t.payload_tie|craw|G729|calibration_negatives_exact\endcsname{6}
\expandafter\def\csname cvd@g2t.payload_tie|craw|G729|calibration_negatives_exact\endcsname{5{,}567}
\expandafter\def\csname cv@g2t.payload_tie|craw|NB475|calibration_negatives_exact\endcsname{2}
\expandafter\def\csname cvn@g2t.payload_tie|craw|NB475|calibration_negatives_exact\endcsname{2}
\expandafter\def\csname cvd@g2t.payload_tie|craw|NB475|calibration_negatives_exact\endcsname{5{,}567}
\expandafter\def\csname cv@g2t.payload_tie|craw|NB74|calibration_negatives_exact\endcsname{1}
\expandafter\def\csname cvn@g2t.payload_tie|craw|NB74|calibration_negatives_exact\endcsname{1}
\expandafter\def\csname cvd@g2t.payload_tie|craw|NB74|calibration_negatives_exact\endcsname{5{,}567}
\expandafter\def\csname cv@g2t.payload_tie|craw|OP24_rand3_fec|calibration_negatives_exact\endcsname{13}
\expandafter\def\csname cvn@g2t.payload_tie|craw|OP24_rand3_fec|calibration_negatives_exact\endcsname{13}
\expandafter\def\csname cvd@g2t.payload_tie|craw|OP24_rand3_fec|calibration_negatives_exact\endcsname{5{,}567}
\expandafter\def\csname cv@g2t.payload_tie|craw|P1_rand3|calibration_negatives_exact\endcsname{6}
\expandafter\def\csname cvn@g2t.payload_tie|craw|P1_rand3|calibration_negatives_exact\endcsname{6}
\expandafter\def\csname cvd@g2t.payload_tie|craw|P1_rand3|calibration_negatives_exact\endcsname{5{,}567}
\expandafter\def\csname cv@g2t.payload_tie|craw|P2_jbm5|calibration_negatives_exact\endcsname{6}
\expandafter\def\csname cvn@g2t.payload_tie|craw|P2_jbm5|calibration_negatives_exact\endcsname{6}
\expandafter\def\csname cvd@g2t.payload_tie|craw|P2_jbm5|calibration_negatives_exact\endcsname{5{,}567}
\expandafter\def\csname cv@g2t.payload_tie|craw|P3_rand3|calibration_negatives_exact\endcsname{4}
\expandafter\def\csname cvn@g2t.payload_tie|craw|P3_rand3|calibration_negatives_exact\endcsname{4}
\expandafter\def\csname cvd@g2t.payload_tie|craw|P3_rand3|calibration_negatives_exact\endcsname{5{,}567}
\expandafter\def\csname cv@g2t.payload_tie|craw|WB660|calibration_negatives_exact\endcsname{4}
\expandafter\def\csname cvn@g2t.payload_tie|craw|WB660|calibration_negatives_exact\endcsname{4}
\expandafter\def\csname cvd@g2t.payload_tie|craw|WB660|calibration_negatives_exact\endcsname{5{,}567}
\expandafter\def\csname cv@g2t.payload_tie|random_match_probability_10bit\endcsname{0.000977}
\expandafter\def\csname cvn@g2t.payload_tie|random_match_probability_10bit\endcsname{1}
\expandafter\def\csname cvd@g2t.payload_tie|random_match_probability_10bit\endcsname{1{,}024}
\expandafter\def\csname cv@g3.1a|masknet|FPR_default_hat|C0|appraisal\endcsname{0.0054}
\expandafter\def\csname cvn@g3.1a|masknet|FPR_default_hat|C0|appraisal\endcsname{30}
\expandafter\def\csname cvd@g3.1a|masknet|FPR_default_hat|C0|appraisal\endcsname{5{,}559}
\expandafter\def\csname cv@g3.1a|masknet|FPR_default_hat|P1+A|appraisal\endcsname{0.00756}
\expandafter\def\csname cvn@g3.1a|masknet|FPR_default_hat|P1+A|appraisal\endcsname{42}
\expandafter\def\csname cvd@g3.1a|masknet|FPR_default_hat|P1+A|appraisal\endcsname{5{,}559}
\expandafter\def\csname cv@g3.1a|masknet|FPR_default_hat|P1|appraisal\endcsname{0.00774}
\expandafter\def\csname cvn@g3.1a|masknet|FPR_default_hat|P1|appraisal\endcsname{43}
\expandafter\def\csname cvd@g3.1a|masknet|FPR_default_hat|P1|appraisal\endcsname{5{,}559}
\expandafter\def\csname cv@g3.1a|masknet|FPR_default_hat|P2+A|appraisal\endcsname{0.00666}
\expandafter\def\csname cvn@g3.1a|masknet|FPR_default_hat|P2+A|appraisal\endcsname{37}
\expandafter\def\csname cvd@g3.1a|masknet|FPR_default_hat|P2+A|appraisal\endcsname{5{,}559}
\expandafter\def\csname cv@g3.1a|masknet|FPR_default_hat|P2|appraisal\endcsname{0.00666}
\expandafter\def\csname cvn@g3.1a|masknet|FPR_default_hat|P2|appraisal\endcsname{37}
\expandafter\def\csname cvd@g3.1a|masknet|FPR_default_hat|P2|appraisal\endcsname{5{,}559}
\expandafter\def\csname cv@g3.1a|masknet|FPR_default_hat|P3+A|appraisal\endcsname{0.00576}
\expandafter\def\csname cvn@g3.1a|masknet|FPR_default_hat|P3+A|appraisal\endcsname{32}
\expandafter\def\csname cvd@g3.1a|masknet|FPR_default_hat|P3+A|appraisal\endcsname{5{,}559}
\expandafter\def\csname cv@g3.1a|masknet|FPR_default_hat|P3|appraisal\endcsname{0.00468}
\expandafter\def\csname cvn@g3.1a|masknet|FPR_default_hat|P3|appraisal\endcsname{26}
\expandafter\def\csname cvd@g3.1a|masknet|FPR_default_hat|P3|appraisal\endcsname{5{,}559}
\expandafter\def\csname cv@g3.1a|masknet|FPR_default_hat|P4a+A|appraisal\endcsname{0.00576}
\expandafter\def\csname cvn@g3.1a|masknet|FPR_default_hat|P4a+A|appraisal\endcsname{32}
\expandafter\def\csname cvd@g3.1a|masknet|FPR_default_hat|P4a+A|appraisal\endcsname{5{,}559}
\expandafter\def\csname cv@g3.1a|masknet|FPR_default_hat|P4a|appraisal\endcsname{0.0045}
\expandafter\def\csname cvn@g3.1a|masknet|FPR_default_hat|P4a|appraisal\endcsname{25}
\expandafter\def\csname cvd@g3.1a|masknet|FPR_default_hat|P4a|appraisal\endcsname{5{,}559}
\expandafter\def\csname cv@g3.1a|masknet|FPR_ub95|C0\endcsname{0.00415}
\expandafter\def\csname cvn@g3.1a|masknet|FPR_ub95|C0\endcsname{15}
\expandafter\def\csname cvd@g3.1a|masknet|FPR_ub95|C0\endcsname{5{,}559}
\expandafter\def\csname cv@g3.1a|masknet|FPR_ub95|P1\endcsname{0.00213}
\expandafter\def\csname cvn@g3.1a|masknet|FPR_ub95|P1\endcsname{6}
\expandafter\def\csname cvd@g3.1a|masknet|FPR_ub95|P1\endcsname{5{,}559}
\expandafter\def\csname cv@g3.1a|masknet|FPR_ub95|P1+A\endcsname{0.00349}
\expandafter\def\csname cvn@g3.1a|masknet|FPR_ub95|P1+A\endcsname{12}
\expandafter\def\csname cvd@g3.1a|masknet|FPR_ub95|P1+A\endcsname{5{,}559}
\expandafter\def\csname cv@g3.1a|masknet|FPR_ub95|P2\endcsname{0.00393}
\expandafter\def\csname cvn@g3.1a|masknet|FPR_ub95|P2\endcsname{14}
\expandafter\def\csname cvd@g3.1a|masknet|FPR_ub95|P2\endcsname{5{,}559}
\expandafter\def\csname cv@g3.1a|masknet|FPR_ub95|P2+A\endcsname{0.00349}
\expandafter\def\csname cvn@g3.1a|masknet|FPR_ub95|P2+A\endcsname{12}
\expandafter\def\csname cvd@g3.1a|masknet|FPR_ub95|P2+A\endcsname{5{,}559}
\expandafter\def\csname cv@g3.1a|masknet|FPR_ub95|P3\endcsname{0.00213}
\expandafter\def\csname cvn@g3.1a|masknet|FPR_ub95|P3\endcsname{6}
\expandafter\def\csname cvd@g3.1a|masknet|FPR_ub95|P3\endcsname{5{,}559}
\expandafter\def\csname cv@g3.1a|masknet|FPR_ub95|P3+A\endcsname{0.00371}
\expandafter\def\csname cvn@g3.1a|masknet|FPR_ub95|P3+A\endcsname{13}
\expandafter\def\csname cvd@g3.1a|masknet|FPR_ub95|P3+A\endcsname{5{,}559}
\expandafter\def\csname cv@g3.1a|masknet|FPR_ub95|P4a\endcsname{0.00139}
\expandafter\def\csname cvn@g3.1a|masknet|FPR_ub95|P4a\endcsname{3}
\expandafter\def\csname cvd@g3.1a|masknet|FPR_ub95|P4a\endcsname{5{,}559}
\expandafter\def\csname cv@g3.1a|masknet|FPR_ub95|P4a+A\endcsname{0.00189}
\expandafter\def\csname cvn@g3.1a|masknet|FPR_ub95|P4a+A\endcsname{5}
\expandafter\def\csname cvd@g3.1a|masknet|FPR_ub95|P4a+A\endcsname{5{,}559}
\expandafter\def\csname cv@g3.1a|masknet|TPR_calibrated|C0|appraisal\endcsname{0.997}
\expandafter\def\csname cvlo@g3.1a|masknet|TPR_calibrated|C0|appraisal\endcsname{99.0}
\expandafter\def\csname cvhi@g3.1a|masknet|TPR_calibrated|C0|appraisal\endcsname{100.0}
\expandafter\def\csname cvn@g3.1a|masknet|TPR_calibrated|C0|appraisal\endcsname{299}
\expandafter\def\csname cvd@g3.1a|masknet|TPR_calibrated|C0|appraisal\endcsname{300}
\expandafter\def\csname cv@g3.1a|masknet|TPR_calibrated|C0|calibration\endcsname{0.997}
\expandafter\def\csname cvlo@g3.1a|masknet|TPR_calibrated|C0|calibration\endcsname{99.0}
\expandafter\def\csname cvhi@g3.1a|masknet|TPR_calibrated|C0|calibration\endcsname{100.0}
\expandafter\def\csname cvn@g3.1a|masknet|TPR_calibrated|C0|calibration\endcsname{299}
\expandafter\def\csname cvd@g3.1a|masknet|TPR_calibrated|C0|calibration\endcsname{300}
\expandafter\def\csname cv@g3.1a|masknet|TPR_calibrated|P1+A|appraisal\endcsname{1}
\expandafter\def\csname cvlo@g3.1a|masknet|TPR_calibrated|P1+A|appraisal\endcsname{100.0}
\expandafter\def\csname cvhi@g3.1a|masknet|TPR_calibrated|P1+A|appraisal\endcsname{100.0}
\expandafter\def\csname cvn@g3.1a|masknet|TPR_calibrated|P1+A|appraisal\endcsname{300}
\expandafter\def\csname cvd@g3.1a|masknet|TPR_calibrated|P1+A|appraisal\endcsname{300}
\expandafter\def\csname cv@g3.1a|masknet|TPR_calibrated|P1+A|calibration\endcsname{0.99}
\expandafter\def\csname cvlo@g3.1a|masknet|TPR_calibrated|P1+A|calibration\endcsname{97.7}
\expandafter\def\csname cvhi@g3.1a|masknet|TPR_calibrated|P1+A|calibration\endcsname{100.0}
\expandafter\def\csname cvn@g3.1a|masknet|TPR_calibrated|P1+A|calibration\endcsname{297}
\expandafter\def\csname cvd@g3.1a|masknet|TPR_calibrated|P1+A|calibration\endcsname{300}
\expandafter\def\csname cv@g3.1a|masknet|TPR_calibrated|P1|appraisal\endcsname{0.993}
\expandafter\def\csname cvlo@g3.1a|masknet|TPR_calibrated|P1|appraisal\endcsname{98.3}
\expandafter\def\csname cvhi@g3.1a|masknet|TPR_calibrated|P1|appraisal\endcsname{100.0}
\expandafter\def\csname cvn@g3.1a|masknet|TPR_calibrated|P1|appraisal\endcsname{298}
\expandafter\def\csname cvd@g3.1a|masknet|TPR_calibrated|P1|appraisal\endcsname{300}
\expandafter\def\csname cv@g3.1a|masknet|TPR_calibrated|P1|calibration\endcsname{0.987}
\expandafter\def\csname cvlo@g3.1a|masknet|TPR_calibrated|P1|calibration\endcsname{97.0}
\expandafter\def\csname cvhi@g3.1a|masknet|TPR_calibrated|P1|calibration\endcsname{100.0}
\expandafter\def\csname cvn@g3.1a|masknet|TPR_calibrated|P1|calibration\endcsname{296}
\expandafter\def\csname cvd@g3.1a|masknet|TPR_calibrated|P1|calibration\endcsname{300}
\expandafter\def\csname cv@g3.1a|masknet|TPR_calibrated|P2+A|appraisal\endcsname{0.99}
\expandafter\def\csname cvlo@g3.1a|masknet|TPR_calibrated|P2+A|appraisal\endcsname{97.7}
\expandafter\def\csname cvhi@g3.1a|masknet|TPR_calibrated|P2+A|appraisal\endcsname{100.0}
\expandafter\def\csname cvn@g3.1a|masknet|TPR_calibrated|P2+A|appraisal\endcsname{297}
\expandafter\def\csname cvd@g3.1a|masknet|TPR_calibrated|P2+A|appraisal\endcsname{300}
\expandafter\def\csname cv@g3.1a|masknet|TPR_calibrated|P2+A|calibration\endcsname{0.983}
\expandafter\def\csname cvlo@g3.1a|masknet|TPR_calibrated|P2+A|calibration\endcsname{96.9}
\expandafter\def\csname cvhi@g3.1a|masknet|TPR_calibrated|P2+A|calibration\endcsname{99.7}
\expandafter\def\csname cvn@g3.1a|masknet|TPR_calibrated|P2+A|calibration\endcsname{295}
\expandafter\def\csname cvd@g3.1a|masknet|TPR_calibrated|P2+A|calibration\endcsname{300}
\expandafter\def\csname cv@g3.1a|masknet|TPR_calibrated|P2|appraisal\endcsname{0.993}
\expandafter\def\csname cvlo@g3.1a|masknet|TPR_calibrated|P2|appraisal\endcsname{98.3}
\expandafter\def\csname cvhi@g3.1a|masknet|TPR_calibrated|P2|appraisal\endcsname{100.0}
\expandafter\def\csname cvn@g3.1a|masknet|TPR_calibrated|P2|appraisal\endcsname{298}
\expandafter\def\csname cvd@g3.1a|masknet|TPR_calibrated|P2|appraisal\endcsname{300}
\expandafter\def\csname cv@g3.1a|masknet|TPR_calibrated|P2|calibration\endcsname{0.98}
\expandafter\def\csname cvlo@g3.1a|masknet|TPR_calibrated|P2|calibration\endcsname{96.0}
\expandafter\def\csname cvhi@g3.1a|masknet|TPR_calibrated|P2|calibration\endcsname{99.7}
\expandafter\def\csname cvn@g3.1a|masknet|TPR_calibrated|P2|calibration\endcsname{294}
\expandafter\def\csname cvd@g3.1a|masknet|TPR_calibrated|P2|calibration\endcsname{300}
\expandafter\def\csname cv@g3.1a|masknet|TPR_calibrated|P3+A|appraisal\endcsname{0.86}
\expandafter\def\csname cvlo@g3.1a|masknet|TPR_calibrated|P3+A|appraisal\endcsname{80.0}
\expandafter\def\csname cvhi@g3.1a|masknet|TPR_calibrated|P3+A|appraisal\endcsname{91.1}
\expandafter\def\csname cvn@g3.1a|masknet|TPR_calibrated|P3+A|appraisal\endcsname{258}
\expandafter\def\csname cvd@g3.1a|masknet|TPR_calibrated|P3+A|appraisal\endcsname{300}
\expandafter\def\csname cv@g3.1a|masknet|TPR_calibrated|P3+A|calibration\endcsname{0.903}
\expandafter\def\csname cvlo@g3.1a|masknet|TPR_calibrated|P3+A|calibration\endcsname{86.6}
\expandafter\def\csname cvhi@g3.1a|masknet|TPR_calibrated|P3+A|calibration\endcsname{93.8}
\expandafter\def\csname cvn@g3.1a|masknet|TPR_calibrated|P3+A|calibration\endcsname{271}
\expandafter\def\csname cvd@g3.1a|masknet|TPR_calibrated|P3+A|calibration\endcsname{300}
\expandafter\def\csname cv@g3.1a|masknet|TPR_calibrated|P3|appraisal\endcsname{0.787}
\expandafter\def\csname cvlo@g3.1a|masknet|TPR_calibrated|P3|appraisal\endcsname{71.5}
\expandafter\def\csname cvhi@g3.1a|masknet|TPR_calibrated|P3|appraisal\endcsname{85.4}
\expandafter\def\csname cvn@g3.1a|masknet|TPR_calibrated|P3|appraisal\endcsname{236}
\expandafter\def\csname cvd@g3.1a|masknet|TPR_calibrated|P3|appraisal\endcsname{300}
\expandafter\def\csname cv@g3.1a|masknet|TPR_calibrated|P3|calibration\endcsname{0.83}
\expandafter\def\csname cvlo@g3.1a|masknet|TPR_calibrated|P3|calibration\endcsname{77.7}
\expandafter\def\csname cvhi@g3.1a|masknet|TPR_calibrated|P3|calibration\endcsname{87.8}
\expandafter\def\csname cvn@g3.1a|masknet|TPR_calibrated|P3|calibration\endcsname{249}
\expandafter\def\csname cvd@g3.1a|masknet|TPR_calibrated|P3|calibration\endcsname{300}
\expandafter\def\csname cv@g3.1a|masknet|TPR_calibrated|P4a+A|appraisal\endcsname{0.647}
\expandafter\def\csname cvlo@g3.1a|masknet|TPR_calibrated|P4a+A|appraisal\endcsname{56.5}
\expandafter\def\csname cvhi@g3.1a|masknet|TPR_calibrated|P4a+A|appraisal\endcsname{72.9}
\expandafter\def\csname cvn@g3.1a|masknet|TPR_calibrated|P4a+A|appraisal\endcsname{194}
\expandafter\def\csname cvd@g3.1a|masknet|TPR_calibrated|P4a+A|appraisal\endcsname{300}
\expandafter\def\csname cv@g3.1a|masknet|TPR_calibrated|P4a+A|calibration\endcsname{0.64}
\expandafter\def\csname cvlo@g3.1a|masknet|TPR_calibrated|P4a+A|calibration\endcsname{56.1}
\expandafter\def\csname cvhi@g3.1a|masknet|TPR_calibrated|P4a+A|calibration\endcsname{71.5}
\expandafter\def\csname cvn@g3.1a|masknet|TPR_calibrated|P4a+A|calibration\endcsname{192}
\expandafter\def\csname cvd@g3.1a|masknet|TPR_calibrated|P4a+A|calibration\endcsname{300}
\expandafter\def\csname cv@g3.1a|masknet|TPR_calibrated|P4a|appraisal\endcsname{0.6}
\expandafter\def\csname cvlo@g3.1a|masknet|TPR_calibrated|P4a|appraisal\endcsname{51.7}
\expandafter\def\csname cvhi@g3.1a|masknet|TPR_calibrated|P4a|appraisal\endcsname{68.6}
\expandafter\def\csname cvn@g3.1a|masknet|TPR_calibrated|P4a|appraisal\endcsname{180}
\expandafter\def\csname cvd@g3.1a|masknet|TPR_calibrated|P4a|appraisal\endcsname{300}
\expandafter\def\csname cv@g3.1a|masknet|TPR_calibrated|P4a|calibration\endcsname{0.597}
\expandafter\def\csname cvlo@g3.1a|masknet|TPR_calibrated|P4a|calibration\endcsname{51.7}
\expandafter\def\csname cvhi@g3.1a|masknet|TPR_calibrated|P4a|calibration\endcsname{67.5}
\expandafter\def\csname cvn@g3.1a|masknet|TPR_calibrated|P4a|calibration\endcsname{179}
\expandafter\def\csname cvd@g3.1a|masknet|TPR_calibrated|P4a|calibration\endcsname{300}
\expandafter\def\csname cv@g3.1a|masknet|TPR_default|C0|appraisal\endcsname{1}
\expandafter\def\csname cvlo@g3.1a|masknet|TPR_default|C0|appraisal\endcsname{100.0}
\expandafter\def\csname cvhi@g3.1a|masknet|TPR_default|C0|appraisal\endcsname{100.0}
\expandafter\def\csname cvn@g3.1a|masknet|TPR_default|C0|appraisal\endcsname{300}
\expandafter\def\csname cvd@g3.1a|masknet|TPR_default|C0|appraisal\endcsname{300}
\expandafter\def\csname cv@g3.1a|masknet|TPR_default|C0|calibration\endcsname{1}
\expandafter\def\csname cvlo@g3.1a|masknet|TPR_default|C0|calibration\endcsname{100.0}
\expandafter\def\csname cvhi@g3.1a|masknet|TPR_default|C0|calibration\endcsname{100.0}
\expandafter\def\csname cvn@g3.1a|masknet|TPR_default|C0|calibration\endcsname{300}
\expandafter\def\csname cvd@g3.1a|masknet|TPR_default|C0|calibration\endcsname{300}
\expandafter\def\csname cv@g3.1a|masknet|TPR_default|C1b|appraisal\endcsname{0.973}
\expandafter\def\csname cvlo@g3.1a|masknet|TPR_default|C1b|appraisal\endcsname{94.3}
\expandafter\def\csname cvhi@g3.1a|masknet|TPR_default|C1b|appraisal\endcsname{99.7}
\expandafter\def\csname cvn@g3.1a|masknet|TPR_default|C1b|appraisal\endcsname{292}
\expandafter\def\csname cvd@g3.1a|masknet|TPR_default|C1b|appraisal\endcsname{300}
\expandafter\def\csname cv@g3.1a|masknet|TPR_default|C1b|calibration\endcsname{0.973}
\expandafter\def\csname cvlo@g3.1a|masknet|TPR_default|C1b|calibration\endcsname{95.0}
\expandafter\def\csname cvhi@g3.1a|masknet|TPR_default|C1b|calibration\endcsname{99.3}
\expandafter\def\csname cvn@g3.1a|masknet|TPR_default|C1b|calibration\endcsname{292}
\expandafter\def\csname cvd@g3.1a|masknet|TPR_default|C1b|calibration\endcsname{300}
\expandafter\def\csname cv@g3.1a|masknet|TPR_default|P1+A|appraisal\endcsname{1}
\expandafter\def\csname cvlo@g3.1a|masknet|TPR_default|P1+A|appraisal\endcsname{100.0}
\expandafter\def\csname cvhi@g3.1a|masknet|TPR_default|P1+A|appraisal\endcsname{100.0}
\expandafter\def\csname cvn@g3.1a|masknet|TPR_default|P1+A|appraisal\endcsname{300}
\expandafter\def\csname cvd@g3.1a|masknet|TPR_default|P1+A|appraisal\endcsname{300}
\expandafter\def\csname cv@g3.1a|masknet|TPR_default|P1+A|calibration\endcsname{0.997}
\expandafter\def\csname cvlo@g3.1a|masknet|TPR_default|P1+A|calibration\endcsname{99.0}
\expandafter\def\csname cvhi@g3.1a|masknet|TPR_default|P1+A|calibration\endcsname{100.0}
\expandafter\def\csname cvn@g3.1a|masknet|TPR_default|P1+A|calibration\endcsname{299}
\expandafter\def\csname cvd@g3.1a|masknet|TPR_default|P1+A|calibration\endcsname{300}
\expandafter\def\csname cv@g3.1a|masknet|TPR_default|P1|appraisal\endcsname{0.997}
\expandafter\def\csname cvlo@g3.1a|masknet|TPR_default|P1|appraisal\endcsname{99.0}
\expandafter\def\csname cvhi@g3.1a|masknet|TPR_default|P1|appraisal\endcsname{100.0}
\expandafter\def\csname cvn@g3.1a|masknet|TPR_default|P1|appraisal\endcsname{299}
\expandafter\def\csname cvd@g3.1a|masknet|TPR_default|P1|appraisal\endcsname{300}
\expandafter\def\csname cv@g3.1a|masknet|TPR_default|P1|calibration\endcsname{1}
\expandafter\def\csname cvlo@g3.1a|masknet|TPR_default|P1|calibration\endcsname{100.0}
\expandafter\def\csname cvhi@g3.1a|masknet|TPR_default|P1|calibration\endcsname{100.0}
\expandafter\def\csname cvn@g3.1a|masknet|TPR_default|P1|calibration\endcsname{300}
\expandafter\def\csname cvd@g3.1a|masknet|TPR_default|P1|calibration\endcsname{300}
\expandafter\def\csname cv@g3.1a|masknet|TPR_default|P2+A|appraisal\endcsname{1}
\expandafter\def\csname cvlo@g3.1a|masknet|TPR_default|P2+A|appraisal\endcsname{100.0}
\expandafter\def\csname cvhi@g3.1a|masknet|TPR_default|P2+A|appraisal\endcsname{100.0}
\expandafter\def\csname cvn@g3.1a|masknet|TPR_default|P2+A|appraisal\endcsname{300}
\expandafter\def\csname cvd@g3.1a|masknet|TPR_default|P2+A|appraisal\endcsname{300}
\expandafter\def\csname cv@g3.1a|masknet|TPR_default|P2+A|calibration\endcsname{0.997}
\expandafter\def\csname cvlo@g3.1a|masknet|TPR_default|P2+A|calibration\endcsname{99.0}
\expandafter\def\csname cvhi@g3.1a|masknet|TPR_default|P2+A|calibration\endcsname{100.0}
\expandafter\def\csname cvn@g3.1a|masknet|TPR_default|P2+A|calibration\endcsname{299}
\expandafter\def\csname cvd@g3.1a|masknet|TPR_default|P2+A|calibration\endcsname{300}
\expandafter\def\csname cv@g3.1a|masknet|TPR_default|P2|appraisal\endcsname{0.997}
\expandafter\def\csname cvlo@g3.1a|masknet|TPR_default|P2|appraisal\endcsname{99.0}
\expandafter\def\csname cvhi@g3.1a|masknet|TPR_default|P2|appraisal\endcsname{100.0}
\expandafter\def\csname cvn@g3.1a|masknet|TPR_default|P2|appraisal\endcsname{299}
\expandafter\def\csname cvd@g3.1a|masknet|TPR_default|P2|appraisal\endcsname{300}
\expandafter\def\csname cv@g3.1a|masknet|TPR_default|P2|calibration\endcsname{0.99}
\expandafter\def\csname cvlo@g3.1a|masknet|TPR_default|P2|calibration\endcsname{97.7}
\expandafter\def\csname cvhi@g3.1a|masknet|TPR_default|P2|calibration\endcsname{100.0}
\expandafter\def\csname cvn@g3.1a|masknet|TPR_default|P2|calibration\endcsname{297}
\expandafter\def\csname cvd@g3.1a|masknet|TPR_default|P2|calibration\endcsname{300}
\expandafter\def\csname cv@g3.1a|masknet|TPR_default|P3+A|appraisal\endcsname{0.923}
\expandafter\def\csname cvlo@g3.1a|masknet|TPR_default|P3+A|appraisal\endcsname{88.0}
\expandafter\def\csname cvhi@g3.1a|masknet|TPR_default|P3+A|appraisal\endcsname{96.0}
\expandafter\def\csname cvn@g3.1a|masknet|TPR_default|P3+A|appraisal\endcsname{277}
\expandafter\def\csname cvd@g3.1a|masknet|TPR_default|P3+A|appraisal\endcsname{300}
\expandafter\def\csname cv@g3.1a|masknet|TPR_default|P3+A|calibration\endcsname{0.957}
\expandafter\def\csname cvlo@g3.1a|masknet|TPR_default|P3+A|calibration\endcsname{92.9}
\expandafter\def\csname cvhi@g3.1a|masknet|TPR_default|P3+A|calibration\endcsname{98.3}
\expandafter\def\csname cvn@g3.1a|masknet|TPR_default|P3+A|calibration\endcsname{287}
\expandafter\def\csname cvd@g3.1a|masknet|TPR_default|P3+A|calibration\endcsname{300}
\expandafter\def\csname cv@g3.1a|masknet|TPR_default|P3|appraisal\endcsname{0.887}
\expandafter\def\csname cvlo@g3.1a|masknet|TPR_default|P3|appraisal\endcsname{83.6}
\expandafter\def\csname cvhi@g3.1a|masknet|TPR_default|P3|appraisal\endcsname{93.2}
\expandafter\def\csname cvn@g3.1a|masknet|TPR_default|P3|appraisal\endcsname{266}
\expandafter\def\csname cvd@g3.1a|masknet|TPR_default|P3|appraisal\endcsname{300}
\expandafter\def\csname cv@g3.1a|masknet|TPR_default|P3|calibration\endcsname{0.907}
\expandafter\def\csname cvlo@g3.1a|masknet|TPR_default|P3|calibration\endcsname{86.8}
\expandafter\def\csname cvhi@g3.1a|masknet|TPR_default|P3|calibration\endcsname{94.3}
\expandafter\def\csname cvn@g3.1a|masknet|TPR_default|P3|calibration\endcsname{272}
\expandafter\def\csname cvd@g3.1a|masknet|TPR_default|P3|calibration\endcsname{300}
\expandafter\def\csname cv@g3.1a|masknet|TPR_default|P4a+A|appraisal\endcsname{0.77}
\expandafter\def\csname cvlo@g3.1a|masknet|TPR_default|P4a+A|appraisal\endcsname{70.2}
\expandafter\def\csname cvhi@g3.1a|masknet|TPR_default|P4a+A|appraisal\endcsname{83.4}
\expandafter\def\csname cvn@g3.1a|masknet|TPR_default|P4a+A|appraisal\endcsname{231}
\expandafter\def\csname cvd@g3.1a|masknet|TPR_default|P4a+A|appraisal\endcsname{300}
\expandafter\def\csname cv@g3.1a|masknet|TPR_default|P4a+A|calibration\endcsname{0.783}
\expandafter\def\csname cvlo@g3.1a|masknet|TPR_default|P4a+A|calibration\endcsname{71.9}
\expandafter\def\csname cvhi@g3.1a|masknet|TPR_default|P4a+A|calibration\endcsname{84.5}
\expandafter\def\csname cvn@g3.1a|masknet|TPR_default|P4a+A|calibration\endcsname{235}
\expandafter\def\csname cvd@g3.1a|masknet|TPR_default|P4a+A|calibration\endcsname{300}
\expandafter\def\csname cv@g3.1a|masknet|TPR_default|P4a|appraisal\endcsname{0.75}
\expandafter\def\csname cvlo@g3.1a|masknet|TPR_default|P4a|appraisal\endcsname{67.4}
\expandafter\def\csname cvhi@g3.1a|masknet|TPR_default|P4a|appraisal\endcsname{81.9}
\expandafter\def\csname cvn@g3.1a|masknet|TPR_default|P4a|appraisal\endcsname{225}
\expandafter\def\csname cvd@g3.1a|masknet|TPR_default|P4a|appraisal\endcsname{300}
\expandafter\def\csname cv@g3.1a|masknet|TPR_default|P4a|calibration\endcsname{0.723}
\expandafter\def\csname cvlo@g3.1a|masknet|TPR_default|P4a|calibration\endcsname{65.7}
\expandafter\def\csname cvhi@g3.1a|masknet|TPR_default|P4a|calibration\endcsname{78.7}
\expandafter\def\csname cvn@g3.1a|masknet|TPR_default|P4a|calibration\endcsname{217}
\expandafter\def\csname cvd@g3.1a|masknet|TPR_default|P4a|calibration\endcsname{300}
\expandafter\def\csname cv@g3.1a|masknet|TPR_default|clean|appraisal\endcsname{1}
\expandafter\def\csname cvlo@g3.1a|masknet|TPR_default|clean|appraisal\endcsname{100.0}
\expandafter\def\csname cvhi@g3.1a|masknet|TPR_default|clean|appraisal\endcsname{100.0}
\expandafter\def\csname cvn@g3.1a|masknet|TPR_default|clean|appraisal\endcsname{300}
\expandafter\def\csname cvd@g3.1a|masknet|TPR_default|clean|appraisal\endcsname{300}
\expandafter\def\csname cv@g3.1a|masknet|TPR_default|clean|calibration\endcsname{1}
\expandafter\def\csname cvlo@g3.1a|masknet|TPR_default|clean|calibration\endcsname{100.0}
\expandafter\def\csname cvhi@g3.1a|masknet|TPR_default|clean|calibration\endcsname{100.0}
\expandafter\def\csname cvn@g3.1a|masknet|TPR_default|clean|calibration\endcsname{300}
\expandafter\def\csname cvd@g3.1a|masknet|TPR_default|clean|calibration\endcsname{300}
\expandafter\def\csname cv@g3.1a|masknet|detect_s_per_audio_s|cpu_nt2\endcsname{0.26}
\expandafter\def\csname cvd@g3.1a|masknet|detect_s_per_audio_s|cpu_nt2\endcsname{5}
\expandafter\def\csname cv@g3.1a|masknet|drop|P1\endcsname{0.0033}
\expandafter\def\csname cvlo@g3.1a|masknet|drop|P1\endcsname{0}
\expandafter\def\csname cvhi@g3.1a|masknet|drop|P1\endcsname{0.0101}
\expandafter\def\csname cvd@g3.1a|masknet|drop|P1\endcsname{300}
\expandafter\def\csname cv@g3.1a|masknet|drop|P2\endcsname{0.0033}
\expandafter\def\csname cvlo@g3.1a|masknet|drop|P2\endcsname{0}
\expandafter\def\csname cvhi@g3.1a|masknet|drop|P2\endcsname{0.0101}
\expandafter\def\csname cvd@g3.1a|masknet|drop|P2\endcsname{300}
\expandafter\def\csname cv@g3.1a|masknet|drop|P3\endcsname{0.0867}
\expandafter\def\csname cvlo@g3.1a|masknet|drop|P3\endcsname{0.0407}
\expandafter\def\csname cvhi@g3.1a|masknet|drop|P3\endcsname{0.136}
\expandafter\def\csname cvd@g3.1a|masknet|drop|P3\endcsname{300}
\expandafter\def\csname cv@g3.1a|masknet|drop|P4a\endcsname{0.223}
\expandafter\def\csname cvlo@g3.1a|masknet|drop|P4a\endcsname{0.158}
\expandafter\def\csname cvhi@g3.1a|masknet|drop|P4a\endcsname{0.298}
\expandafter\def\csname cvd@g3.1a|masknet|drop|P4a\endcsname{300}
\expandafter\def\csname cv@g3.1a|masknet|embed_s_per_audio_s|cpu_nt2\endcsname{0.756}
\expandafter\def\csname cvd@g3.1a|masknet|embed_s_per_audio_s|cpu_nt2\endcsname{5}
\expandafter\def\csname cv@g3.1a|masknet|posctrl|marked_detected\endcsname{1}
\expandafter\def\csname cvn@g3.1a|masknet|posctrl|marked_detected\endcsname{5}
\expandafter\def\csname cvd@g3.1a|masknet|posctrl|marked_detected\endcsname{5}
\expandafter\def\csname cv@g3.1a|masknet|posctrl|unmarked_detected\endcsname{0}
\expandafter\def\csname cvn@g3.1a|masknet|posctrl|unmarked_detected\endcsname{0}
\expandafter\def\csname cvd@g3.1a|masknet|posctrl|unmarked_detected\endcsname{5}
\expandafter\def\csname cv@g3.1a|masknet|quality_NI\endcsname{False}
\expandafter\def\csname cvd@g3.1a|masknet|quality_NI\endcsname{300}
\expandafter\def\csname cv@g3.1a|masknet|quality_median|calibration|pesq_wb\endcsname{2.86}
\expandafter\def\csname cvd@g3.1a|masknet|quality_median|calibration|pesq_wb\endcsname{300}
\expandafter\def\csname cv@g3.1a|masknet|quality_median|calibration|stoi\endcsname{0.939}
\expandafter\def\csname cvd@g3.1a|masknet|quality_median|calibration|stoi\endcsname{300}
\expandafter\def\csname cv@g3.1a|masknet|quality_median|calibration|utmos\endcsname{3.54}
\expandafter\def\csname cvd@g3.1a|masknet|quality_median|calibration|utmos\endcsname{300}
\expandafter\def\csname cv@g3.1a|masknet|quality_median|calibration|visqol\endcsname{3.86}
\expandafter\def\csname cvd@g3.1a|masknet|quality_median|calibration|visqol\endcsname{300}
\expandafter\def\csname cv@g3.1a|masknet|tau|C0\endcsname{0.789}
\expandafter\def\csname cvd@g3.1a|masknet|tau|C0\endcsname{5{,}567}
\expandafter\def\csname cv@g3.1a|masknet|tau|P1\endcsname{1.18}
\expandafter\def\csname cvd@g3.1a|masknet|tau|P1\endcsname{5{,}567}
\expandafter\def\csname cv@g3.1a|masknet|tau|P1+A\endcsname{0.835}
\expandafter\def\csname cvd@g3.1a|masknet|tau|P1+A\endcsname{5{,}567}
\expandafter\def\csname cv@g3.1a|masknet|tau|P2\endcsname{0.741}
\expandafter\def\csname cvd@g3.1a|masknet|tau|P2\endcsname{5{,}567}
\expandafter\def\csname cv@g3.1a|masknet|tau|P2+A\endcsname{1.33}
\expandafter\def\csname cvd@g3.1a|masknet|tau|P2+A\endcsname{5{,}567}
\expandafter\def\csname cv@g3.1a|masknet|tau|P3\endcsname{0.901}
\expandafter\def\csname cvd@g3.1a|masknet|tau|P3\endcsname{5{,}567}
\expandafter\def\csname cv@g3.1a|masknet|tau|P3+A\endcsname{0.775}
\expandafter\def\csname cvd@g3.1a|masknet|tau|P3+A\endcsname{5{,}567}
\expandafter\def\csname cv@g3.1a|masknet|tau|P4a\endcsname{0.908}
\expandafter\def\csname cvd@g3.1a|masknet|tau|P4a\endcsname{5{,}567}
\expandafter\def\csname cv@g3.1a|masknet|tau|P4a+A\endcsname{0.855}
\expandafter\def\csname cvd@g3.1a|masknet|tau|P4a+A\endcsname{5{,}567}
\expandafter\def\csname cv@g3.1b|xlsr_mamba_la|eer|la19_eval_400\endcsname{0.5\%}
\expandafter\def\csname cvd@g3.1b|xlsr_mamba_la|eer|la19_eval_400\endcsname{400}
\expandafter\def\csname cv@g3.1b|xlsr_mamba_la|s_per_audio_s|cpu_nt2\endcsname{0.813}
\expandafter\def\csname cvd@g3.1b|xlsr_mamba_la|s_per_audio_s|cpu_nt2\endcsname{400}
\expandafter\def\csname cv@g3.2|b1|FPR_default_or_hat|audioseal_base|C0\endcsname{0}
\expandafter\def\csname cvn@g3.2|b1|FPR_default_or_hat|audioseal_base|C0\endcsname{0}
\expandafter\def\csname cvd@g3.2|b1|FPR_default_or_hat|audioseal_base|C0\endcsname{5{,}559}
\expandafter\def\csname cv@g3.2|b1|FPR_default_or_hat|audioseal_base|C1b\endcsname{0}
\expandafter\def\csname cvn@g3.2|b1|FPR_default_or_hat|audioseal_base|C1b\endcsname{0}
\expandafter\def\csname cvd@g3.2|b1|FPR_default_or_hat|audioseal_base|C1b\endcsname{5{,}559}
\expandafter\def\csname cv@g3.2|b1|FPR_default_or_hat|audioseal_base|P1\endcsname{0}
\expandafter\def\csname cvn@g3.2|b1|FPR_default_or_hat|audioseal_base|P1\endcsname{0}
\expandafter\def\csname cvd@g3.2|b1|FPR_default_or_hat|audioseal_base|P1\endcsname{5{,}559}
\expandafter\def\csname cv@g3.2|b1|FPR_default_or_hat|audioseal_base|P1+A\endcsname{0}
\expandafter\def\csname cvn@g3.2|b1|FPR_default_or_hat|audioseal_base|P1+A\endcsname{0}
\expandafter\def\csname cvd@g3.2|b1|FPR_default_or_hat|audioseal_base|P1+A\endcsname{5{,}559}
\expandafter\def\csname cv@g3.2|b1|FPR_default_or_hat|audioseal_base|P2\endcsname{0}
\expandafter\def\csname cvn@g3.2|b1|FPR_default_or_hat|audioseal_base|P2\endcsname{0}
\expandafter\def\csname cvd@g3.2|b1|FPR_default_or_hat|audioseal_base|P2\endcsname{5{,}559}
\expandafter\def\csname cv@g3.2|b1|FPR_default_or_hat|audioseal_base|P2+A\endcsname{0}
\expandafter\def\csname cvn@g3.2|b1|FPR_default_or_hat|audioseal_base|P2+A\endcsname{0}
\expandafter\def\csname cvd@g3.2|b1|FPR_default_or_hat|audioseal_base|P2+A\endcsname{5{,}559}
\expandafter\def\csname cv@g3.2|b1|FPR_default_or_hat|audioseal_base|P3\endcsname{0}
\expandafter\def\csname cvn@g3.2|b1|FPR_default_or_hat|audioseal_base|P3\endcsname{0}
\expandafter\def\csname cvd@g3.2|b1|FPR_default_or_hat|audioseal_base|P3\endcsname{5{,}559}
\expandafter\def\csname cv@g3.2|b1|FPR_default_or_hat|audioseal_base|P3+A\endcsname{0}
\expandafter\def\csname cvn@g3.2|b1|FPR_default_or_hat|audioseal_base|P3+A\endcsname{0}
\expandafter\def\csname cvd@g3.2|b1|FPR_default_or_hat|audioseal_base|P3+A\endcsname{5{,}559}
\expandafter\def\csname cv@g3.2|b1|FPR_default_or_hat|audioseal_base|P4a\endcsname{0}
\expandafter\def\csname cvn@g3.2|b1|FPR_default_or_hat|audioseal_base|P4a\endcsname{0}
\expandafter\def\csname cvd@g3.2|b1|FPR_default_or_hat|audioseal_base|P4a\endcsname{5{,}559}
\expandafter\def\csname cv@g3.2|b1|FPR_default_or_hat|audioseal_base|P4a+A\endcsname{0}
\expandafter\def\csname cvn@g3.2|b1|FPR_default_or_hat|audioseal_base|P4a+A\endcsname{0}
\expandafter\def\csname cvd@g3.2|b1|FPR_default_or_hat|audioseal_base|P4a+A\endcsname{5{,}559}
\expandafter\def\csname cv@g3.2|b1|FPR_default_or_hat|aware_tol9|C0\endcsname{0.00648}
\expandafter\def\csname cvn@g3.2|b1|FPR_default_or_hat|aware_tol9|C0\endcsname{36}
\expandafter\def\csname cvd@g3.2|b1|FPR_default_or_hat|aware_tol9|C0\endcsname{5{,}559}
\expandafter\def\csname cv@g3.2|b1|FPR_default_or_hat|aware_tol9|P1\endcsname{0.0045}
\expandafter\def\csname cvn@g3.2|b1|FPR_default_or_hat|aware_tol9|P1\endcsname{25}
\expandafter\def\csname cvd@g3.2|b1|FPR_default_or_hat|aware_tol9|P1\endcsname{5{,}559}
\expandafter\def\csname cv@g3.2|b1|FPR_default_or_hat|aware_tol9|P1+A\endcsname{0.00576}
\expandafter\def\csname cvn@g3.2|b1|FPR_default_or_hat|aware_tol9|P1+A\endcsname{32}
\expandafter\def\csname cvd@g3.2|b1|FPR_default_or_hat|aware_tol9|P1+A\endcsname{5{,}559}
\expandafter\def\csname cv@g3.2|b1|FPR_default_or_hat|aware_tol9|P2\endcsname{0.0045}
\expandafter\def\csname cvn@g3.2|b1|FPR_default_or_hat|aware_tol9|P2\endcsname{25}
\expandafter\def\csname cvd@g3.2|b1|FPR_default_or_hat|aware_tol9|P2\endcsname{5{,}559}
\expandafter\def\csname cv@g3.2|b1|FPR_default_or_hat|aware_tol9|P2+A\endcsname{0.00594}
\expandafter\def\csname cvn@g3.2|b1|FPR_default_or_hat|aware_tol9|P2+A\endcsname{33}
\expandafter\def\csname cvd@g3.2|b1|FPR_default_or_hat|aware_tol9|P2+A\endcsname{5{,}559}
\expandafter\def\csname cv@g3.2|b1|FPR_default_or_hat|aware_tol9|P3\endcsname{0.00342}
\expandafter\def\csname cvn@g3.2|b1|FPR_default_or_hat|aware_tol9|P3\endcsname{19}
\expandafter\def\csname cvd@g3.2|b1|FPR_default_or_hat|aware_tol9|P3\endcsname{5{,}559}
\expandafter\def\csname cv@g3.2|b1|FPR_default_or_hat|aware_tol9|P3+A\endcsname{0.00504}
\expandafter\def\csname cvn@g3.2|b1|FPR_default_or_hat|aware_tol9|P3+A\endcsname{28}
\expandafter\def\csname cvd@g3.2|b1|FPR_default_or_hat|aware_tol9|P3+A\endcsname{5{,}559}
\expandafter\def\csname cv@g3.2|b1|FPR_default_or_hat|aware_tol9|P4a\endcsname{0.00486}
\expandafter\def\csname cvn@g3.2|b1|FPR_default_or_hat|aware_tol9|P4a\endcsname{27}
\expandafter\def\csname cvd@g3.2|b1|FPR_default_or_hat|aware_tol9|P4a\endcsname{5{,}559}
\expandafter\def\csname cv@g3.2|b1|FPR_default_or_hat|aware_tol9|P4a+A\endcsname{0.00558}
\expandafter\def\csname cvn@g3.2|b1|FPR_default_or_hat|aware_tol9|P4a+A\endcsname{31}
\expandafter\def\csname cvd@g3.2|b1|FPR_default_or_hat|aware_tol9|P4a+A\endcsname{5{,}559}
\expandafter\def\csname cv@g3.2|b1|FPR_default_or_hat|perth|C0\endcsname{0.0273}
\expandafter\def\csname cvn@g3.2|b1|FPR_default_or_hat|perth|C0\endcsname{152}
\expandafter\def\csname cvd@g3.2|b1|FPR_default_or_hat|perth|C0\endcsname{5{,}559}
\expandafter\def\csname cv@g3.2|b1|FPR_default_or_hat|perth|C1b\endcsname{0.0174}
\expandafter\def\csname cvn@g3.2|b1|FPR_default_or_hat|perth|C1b\endcsname{97}
\expandafter\def\csname cvd@g3.2|b1|FPR_default_or_hat|perth|C1b\endcsname{5{,}559}
\expandafter\def\csname cv@g3.2|b1|FPR_default_or_hat|perth|P1\endcsname{0.0027}
\expandafter\def\csname cvn@g3.2|b1|FPR_default_or_hat|perth|P1\endcsname{15}
\expandafter\def\csname cvd@g3.2|b1|FPR_default_or_hat|perth|P1\endcsname{5{,}559}
\expandafter\def\csname cv@g3.2|b1|FPR_default_or_hat|perth|P1+A\endcsname{0.00036}
\expandafter\def\csname cvn@g3.2|b1|FPR_default_or_hat|perth|P1+A\endcsname{2}
\expandafter\def\csname cvd@g3.2|b1|FPR_default_or_hat|perth|P1+A\endcsname{5{,}559}
\expandafter\def\csname cv@g3.2|b1|FPR_default_or_hat|perth|P2\endcsname{0.00198}
\expandafter\def\csname cvn@g3.2|b1|FPR_default_or_hat|perth|P2\endcsname{11}
\expandafter\def\csname cvd@g3.2|b1|FPR_default_or_hat|perth|P2\endcsname{5{,}559}
\expandafter\def\csname cv@g3.2|b1|FPR_default_or_hat|perth|P2+A\endcsname{0.00108}
\expandafter\def\csname cvn@g3.2|b1|FPR_default_or_hat|perth|P2+A\endcsname{6}
\expandafter\def\csname cvd@g3.2|b1|FPR_default_or_hat|perth|P2+A\endcsname{5{,}559}
\expandafter\def\csname cv@g3.2|b1|FPR_default_or_hat|perth|P3\endcsname{0.00288}
\expandafter\def\csname cvn@g3.2|b1|FPR_default_or_hat|perth|P3\endcsname{16}
\expandafter\def\csname cvd@g3.2|b1|FPR_default_or_hat|perth|P3\endcsname{5{,}559}
\expandafter\def\csname cv@g3.2|b1|FPR_default_or_hat|perth|P3+A\endcsname{0.00018}
\expandafter\def\csname cvn@g3.2|b1|FPR_default_or_hat|perth|P3+A\endcsname{1}
\expandafter\def\csname cvd@g3.2|b1|FPR_default_or_hat|perth|P3+A\endcsname{5{,}559}
\expandafter\def\csname cv@g3.2|b1|FPR_default_or_hat|perth|P4a\endcsname{0}
\expandafter\def\csname cvn@g3.2|b1|FPR_default_or_hat|perth|P4a\endcsname{0}
\expandafter\def\csname cvd@g3.2|b1|FPR_default_or_hat|perth|P4a\endcsname{5{,}559}
\expandafter\def\csname cv@g3.2|b1|FPR_default_or_hat|perth|P4a+A\endcsname{0.00018}
\expandafter\def\csname cvn@g3.2|b1|FPR_default_or_hat|perth|P4a+A\endcsname{1}
\expandafter\def\csname cvd@g3.2|b1|FPR_default_or_hat|perth|P4a+A\endcsname{5{,}559}
\expandafter\def\csname cv@g3.2|b1|FPR_ub95|audioseal_base|C0\endcsname{0.00139}
\expandafter\def\csname cvn@g3.2|b1|FPR_ub95|audioseal_base|C0\endcsname{3}
\expandafter\def\csname cvd@g3.2|b1|FPR_ub95|audioseal_base|C0\endcsname{5{,}559}
\expandafter\def\csname cv@g3.2|b1|FPR_ub95|audioseal_base|C1b\endcsname{0.00165}
\expandafter\def\csname cvn@g3.2|b1|FPR_ub95|audioseal_base|C1b\endcsname{4}
\expandafter\def\csname cvd@g3.2|b1|FPR_ub95|audioseal_base|C1b\endcsname{5{,}559}
\expandafter\def\csname cv@g3.2|b1|FPR_ub95|audioseal_base|P1\endcsname{0.00139}
\expandafter\def\csname cvn@g3.2|b1|FPR_ub95|audioseal_base|P1\endcsname{3}
\expandafter\def\csname cvd@g3.2|b1|FPR_ub95|audioseal_base|P1\endcsname{5{,}559}
\expandafter\def\csname cv@g3.2|b1|FPR_ub95|audioseal_base|P1+A\endcsname{0.00139}
\expandafter\def\csname cvn@g3.2|b1|FPR_ub95|audioseal_base|P1+A\endcsname{3}
\expandafter\def\csname cvd@g3.2|b1|FPR_ub95|audioseal_base|P1+A\endcsname{5{,}559}
\expandafter\def\csname cv@g3.2|b1|FPR_ub95|audioseal_base|P2\endcsname{0.00113}
\expandafter\def\csname cvn@g3.2|b1|FPR_ub95|audioseal_base|P2\endcsname{2}
\expandafter\def\csname cvd@g3.2|b1|FPR_ub95|audioseal_base|P2\endcsname{5{,}559}
\expandafter\def\csname cv@g3.2|b1|FPR_ub95|audioseal_base|P2+A\endcsname{0.00165}
\expandafter\def\csname cvn@g3.2|b1|FPR_ub95|audioseal_base|P2+A\endcsname{4}
\expandafter\def\csname cvd@g3.2|b1|FPR_ub95|audioseal_base|P2+A\endcsname{5{,}559}
\expandafter\def\csname cv@g3.2|b1|FPR_ub95|audioseal_base|P3\endcsname{0.00236}
\expandafter\def\csname cvn@g3.2|b1|FPR_ub95|audioseal_base|P3\endcsname{7}
\expandafter\def\csname cvd@g3.2|b1|FPR_ub95|audioseal_base|P3\endcsname{5{,}559}
\expandafter\def\csname cv@g3.2|b1|FPR_ub95|audioseal_base|P3+A\endcsname{0.0026}
\expandafter\def\csname cvn@g3.2|b1|FPR_ub95|audioseal_base|P3+A\endcsname{8}
\expandafter\def\csname cvd@g3.2|b1|FPR_ub95|audioseal_base|P3+A\endcsname{5{,}559}
\expandafter\def\csname cv@g3.2|b1|FPR_ub95|audioseal_base|P4a\endcsname{0.00139}
\expandafter\def\csname cvn@g3.2|b1|FPR_ub95|audioseal_base|P4a\endcsname{3}
\expandafter\def\csname cvd@g3.2|b1|FPR_ub95|audioseal_base|P4a\endcsname{5{,}559}
\expandafter\def\csname cv@g3.2|b1|FPR_ub95|audioseal_base|P4a+A\endcsname{0.00189}
\expandafter\def\csname cvn@g3.2|b1|FPR_ub95|audioseal_base|P4a+A\endcsname{5}
\expandafter\def\csname cvd@g3.2|b1|FPR_ub95|audioseal_base|P4a+A\endcsname{5{,}559}
\expandafter\def\csname cv@g3.2|b1|FPR_ub95|aware_tol9|C0\endcsname{0.0026}
\expandafter\def\csname cvn@g3.2|b1|FPR_ub95|aware_tol9|C0\endcsname{8}
\expandafter\def\csname cvd@g3.2|b1|FPR_ub95|aware_tol9|C0\endcsname{5{,}559}
\expandafter\def\csname cv@g3.2|b1|FPR_ub95|aware_tol9|P1\endcsname{0.00371}
\expandafter\def\csname cvn@g3.2|b1|FPR_ub95|aware_tol9|P1\endcsname{13}
\expandafter\def\csname cvd@g3.2|b1|FPR_ub95|aware_tol9|P1\endcsname{5{,}559}
\expandafter\def\csname cv@g3.2|b1|FPR_ub95|aware_tol9|P1+A\endcsname{0.00189}
\expandafter\def\csname cvn@g3.2|b1|FPR_ub95|aware_tol9|P1+A\endcsname{5}
\expandafter\def\csname cvd@g3.2|b1|FPR_ub95|aware_tol9|P1+A\endcsname{5{,}559}
\expandafter\def\csname cv@g3.2|b1|FPR_ub95|aware_tol9|P2\endcsname{0.00282}
\expandafter\def\csname cvn@g3.2|b1|FPR_ub95|aware_tol9|P2\endcsname{9}
\expandafter\def\csname cvd@g3.2|b1|FPR_ub95|aware_tol9|P2\endcsname{5{,}559}
\expandafter\def\csname cv@g3.2|b1|FPR_ub95|aware_tol9|P2+A\endcsname{0.00236}
\expandafter\def\csname cvn@g3.2|b1|FPR_ub95|aware_tol9|P2+A\endcsname{7}
\expandafter\def\csname cvd@g3.2|b1|FPR_ub95|aware_tol9|P2+A\endcsname{5{,}559}
\expandafter\def\csname cv@g3.2|b1|FPR_ub95|aware_tol9|P3\endcsname{0.00189}
\expandafter\def\csname cvn@g3.2|b1|FPR_ub95|aware_tol9|P3\endcsname{5}
\expandafter\def\csname cvd@g3.2|b1|FPR_ub95|aware_tol9|P3\endcsname{5{,}559}
\expandafter\def\csname cv@g3.2|b1|FPR_ub95|aware_tol9|P3+A\endcsname{0.00165}
\expandafter\def\csname cvn@g3.2|b1|FPR_ub95|aware_tol9|P3+A\endcsname{4}
\expandafter\def\csname cvd@g3.2|b1|FPR_ub95|aware_tol9|P3+A\endcsname{5{,}559}
\expandafter\def\csname cv@g3.2|b1|FPR_ub95|aware_tol9|P4a\endcsname{0.00165}
\expandafter\def\csname cvn@g3.2|b1|FPR_ub95|aware_tol9|P4a\endcsname{4}
\expandafter\def\csname cvd@g3.2|b1|FPR_ub95|aware_tol9|P4a\endcsname{5{,}559}
\expandafter\def\csname cv@g3.2|b1|FPR_ub95|aware_tol9|P4a+A\endcsname{0.00139}
\expandafter\def\csname cvn@g3.2|b1|FPR_ub95|aware_tol9|P4a+A\endcsname{3}
\expandafter\def\csname cvd@g3.2|b1|FPR_ub95|aware_tol9|P4a+A\endcsname{5{,}559}
\expandafter\def\csname cv@g3.2|b1|FPR_ub95|perth|C0\endcsname{0.00731}
\expandafter\def\csname cvn@g3.2|b1|FPR_ub95|perth|C0\endcsname{30}
\expandafter\def\csname cvd@g3.2|b1|FPR_ub95|perth|C0\endcsname{5{,}559}
\expandafter\def\csname cv@g3.2|b1|FPR_ub95|perth|C1b\endcsname{0.0048}
\expandafter\def\csname cvn@g3.2|b1|FPR_ub95|perth|C1b\endcsname{18}
\expandafter\def\csname cvd@g3.2|b1|FPR_ub95|perth|C1b\endcsname{5{,}559}
\expandafter\def\csname cv@g3.2|b1|FPR_ub95|perth|P1\endcsname{0.000539}
\expandafter\def\csname cvn@g3.2|b1|FPR_ub95|perth|P1\endcsname{0}
\expandafter\def\csname cvd@g3.2|b1|FPR_ub95|perth|P1\endcsname{5{,}559}
\expandafter\def\csname cv@g3.2|b1|FPR_ub95|perth|P1+A\endcsname{0.000853}
\expandafter\def\csname cvn@g3.2|b1|FPR_ub95|perth|P1+A\endcsname{1}
\expandafter\def\csname cvd@g3.2|b1|FPR_ub95|perth|P1+A\endcsname{5{,}559}
\expandafter\def\csname cv@g3.2|b1|FPR_ub95|perth|P2\endcsname{0.00213}
\expandafter\def\csname cvn@g3.2|b1|FPR_ub95|perth|P2\endcsname{6}
\expandafter\def\csname cvd@g3.2|b1|FPR_ub95|perth|P2\endcsname{5{,}559}
\expandafter\def\csname cv@g3.2|b1|FPR_ub95|perth|P2+A\endcsname{0.00189}
\expandafter\def\csname cvn@g3.2|b1|FPR_ub95|perth|P2+A\endcsname{5}
\expandafter\def\csname cvd@g3.2|b1|FPR_ub95|perth|P2+A\endcsname{5{,}559}
\expandafter\def\csname cv@g3.2|b1|FPR_ub95|perth|P3\endcsname{0.00189}
\expandafter\def\csname cvn@g3.2|b1|FPR_ub95|perth|P3\endcsname{5}
\expandafter\def\csname cvd@g3.2|b1|FPR_ub95|perth|P3\endcsname{5{,}559}
\expandafter\def\csname cv@g3.2|b1|FPR_ub95|perth|P3+A\endcsname{0.000853}
\expandafter\def\csname cvn@g3.2|b1|FPR_ub95|perth|P3+A\endcsname{1}
\expandafter\def\csname cvd@g3.2|b1|FPR_ub95|perth|P3+A\endcsname{5{,}559}
\expandafter\def\csname cv@g3.2|b1|FPR_ub95|perth|P4a\endcsname{0.00113}
\expandafter\def\csname cvn@g3.2|b1|FPR_ub95|perth|P4a\endcsname{2}
\expandafter\def\csname cvd@g3.2|b1|FPR_ub95|perth|P4a\endcsname{5{,}559}
\expandafter\def\csname cv@g3.2|b1|FPR_ub95|perth|P4a+A\endcsname{0.00139}
\expandafter\def\csname cvn@g3.2|b1|FPR_ub95|perth|P4a+A\endcsname{3}
\expandafter\def\csname cvd@g3.2|b1|FPR_ub95|perth|P4a+A\endcsname{5{,}559}
\expandafter\def\csname cv@g3.2|b1|TPR_calibrated|audioseal_base|C0|appraisal\endcsname{1}
\expandafter\def\csname cvlo@g3.2|b1|TPR_calibrated|audioseal_base|C0|appraisal\endcsname{100.0}
\expandafter\def\csname cvhi@g3.2|b1|TPR_calibrated|audioseal_base|C0|appraisal\endcsname{100.0}
\expandafter\def\csname cvn@g3.2|b1|TPR_calibrated|audioseal_base|C0|appraisal\endcsname{300}
\expandafter\def\csname cvd@g3.2|b1|TPR_calibrated|audioseal_base|C0|appraisal\endcsname{300}
\expandafter\def\csname cv@g3.2|b1|TPR_calibrated|audioseal_base|C0|calibration\endcsname{1}
\expandafter\def\csname cvlo@g3.2|b1|TPR_calibrated|audioseal_base|C0|calibration\endcsname{100.0}
\expandafter\def\csname cvhi@g3.2|b1|TPR_calibrated|audioseal_base|C0|calibration\endcsname{100.0}
\expandafter\def\csname cvn@g3.2|b1|TPR_calibrated|audioseal_base|C0|calibration\endcsname{300}
\expandafter\def\csname cvd@g3.2|b1|TPR_calibrated|audioseal_base|C0|calibration\endcsname{300}
\expandafter\def\csname cv@g3.2|b1|TPR_calibrated|audioseal_base|C1b|appraisal\endcsname{1}
\expandafter\def\csname cvlo@g3.2|b1|TPR_calibrated|audioseal_base|C1b|appraisal\endcsname{100.0}
\expandafter\def\csname cvhi@g3.2|b1|TPR_calibrated|audioseal_base|C1b|appraisal\endcsname{100.0}
\expandafter\def\csname cvn@g3.2|b1|TPR_calibrated|audioseal_base|C1b|appraisal\endcsname{300}
\expandafter\def\csname cvd@g3.2|b1|TPR_calibrated|audioseal_base|C1b|appraisal\endcsname{300}
\expandafter\def\csname cv@g3.2|b1|TPR_calibrated|audioseal_base|C1b|calibration\endcsname{1}
\expandafter\def\csname cvlo@g3.2|b1|TPR_calibrated|audioseal_base|C1b|calibration\endcsname{100.0}
\expandafter\def\csname cvhi@g3.2|b1|TPR_calibrated|audioseal_base|C1b|calibration\endcsname{100.0}
\expandafter\def\csname cvn@g3.2|b1|TPR_calibrated|audioseal_base|C1b|calibration\endcsname{300}
\expandafter\def\csname cvd@g3.2|b1|TPR_calibrated|audioseal_base|C1b|calibration\endcsname{300}
\expandafter\def\csname cv@g3.2|b1|TPR_calibrated|audioseal_base|P1+A|appraisal\endcsname{0.59}
\expandafter\def\csname cvlo@g3.2|b1|TPR_calibrated|audioseal_base|P1+A|appraisal\endcsname{51.2}
\expandafter\def\csname cvhi@g3.2|b1|TPR_calibrated|audioseal_base|P1+A|appraisal\endcsname{66.7}
\expandafter\def\csname cvn@g3.2|b1|TPR_calibrated|audioseal_base|P1+A|appraisal\endcsname{177}
\expandafter\def\csname cvd@g3.2|b1|TPR_calibrated|audioseal_base|P1+A|appraisal\endcsname{300}
\expandafter\def\csname cv@g3.2|b1|TPR_calibrated|audioseal_base|P1+A|calibration\endcsname{0.587}
\expandafter\def\csname cvlo@g3.2|b1|TPR_calibrated|audioseal_base|P1+A|calibration\endcsname{51.8}
\expandafter\def\csname cvhi@g3.2|b1|TPR_calibrated|audioseal_base|P1+A|calibration\endcsname{65.4}
\expandafter\def\csname cvn@g3.2|b1|TPR_calibrated|audioseal_base|P1+A|calibration\endcsname{176}
\expandafter\def\csname cvd@g3.2|b1|TPR_calibrated|audioseal_base|P1+A|calibration\endcsname{300}
\expandafter\def\csname cv@g3.2|b1|TPR_calibrated|audioseal_base|P1|appraisal\endcsname{0.99}
\expandafter\def\csname cvlo@g3.2|b1|TPR_calibrated|audioseal_base|P1|appraisal\endcsname{97.4}
\expandafter\def\csname cvhi@g3.2|b1|TPR_calibrated|audioseal_base|P1|appraisal\endcsname{100.0}
\expandafter\def\csname cvn@g3.2|b1|TPR_calibrated|audioseal_base|P1|appraisal\endcsname{297}
\expandafter\def\csname cvd@g3.2|b1|TPR_calibrated|audioseal_base|P1|appraisal\endcsname{300}
\expandafter\def\csname cv@g3.2|b1|TPR_calibrated|audioseal_base|P1|calibration\endcsname{1}
\expandafter\def\csname cvlo@g3.2|b1|TPR_calibrated|audioseal_base|P1|calibration\endcsname{100.0}
\expandafter\def\csname cvhi@g3.2|b1|TPR_calibrated|audioseal_base|P1|calibration\endcsname{100.0}
\expandafter\def\csname cvn@g3.2|b1|TPR_calibrated|audioseal_base|P1|calibration\endcsname{300}
\expandafter\def\csname cvd@g3.2|b1|TPR_calibrated|audioseal_base|P1|calibration\endcsname{300}
\expandafter\def\csname cv@g3.2|b1|TPR_calibrated|audioseal_base|P2+A|appraisal\endcsname{0.46}
\expandafter\def\csname cvlo@g3.2|b1|TPR_calibrated|audioseal_base|P2+A|appraisal\endcsname{38.2}
\expandafter\def\csname cvhi@g3.2|b1|TPR_calibrated|audioseal_base|P2+A|appraisal\endcsname{53.8}
\expandafter\def\csname cvn@g3.2|b1|TPR_calibrated|audioseal_base|P2+A|appraisal\endcsname{138}
\expandafter\def\csname cvd@g3.2|b1|TPR_calibrated|audioseal_base|P2+A|appraisal\endcsname{300}
\expandafter\def\csname cv@g3.2|b1|TPR_calibrated|audioseal_base|P2+A|calibration\endcsname{0.457}
\expandafter\def\csname cvlo@g3.2|b1|TPR_calibrated|audioseal_base|P2+A|calibration\endcsname{38.9}
\expandafter\def\csname cvhi@g3.2|b1|TPR_calibrated|audioseal_base|P2+A|calibration\endcsname{53.0}
\expandafter\def\csname cvn@g3.2|b1|TPR_calibrated|audioseal_base|P2+A|calibration\endcsname{137}
\expandafter\def\csname cvd@g3.2|b1|TPR_calibrated|audioseal_base|P2+A|calibration\endcsname{300}
\expandafter\def\csname cv@g3.2|b1|TPR_calibrated|audioseal_base|P2|appraisal\endcsname{0.967}
\expandafter\def\csname cvlo@g3.2|b1|TPR_calibrated|audioseal_base|P2|appraisal\endcsname{93.6}
\expandafter\def\csname cvhi@g3.2|b1|TPR_calibrated|audioseal_base|P2|appraisal\endcsname{99.0}
\expandafter\def\csname cvn@g3.2|b1|TPR_calibrated|audioseal_base|P2|appraisal\endcsname{290}
\expandafter\def\csname cvd@g3.2|b1|TPR_calibrated|audioseal_base|P2|appraisal\endcsname{300}
\expandafter\def\csname cv@g3.2|b1|TPR_calibrated|audioseal_base|P2|calibration\endcsname{0.99}
\expandafter\def\csname cvlo@g3.2|b1|TPR_calibrated|audioseal_base|P2|calibration\endcsname{97.7}
\expandafter\def\csname cvhi@g3.2|b1|TPR_calibrated|audioseal_base|P2|calibration\endcsname{100.0}
\expandafter\def\csname cvn@g3.2|b1|TPR_calibrated|audioseal_base|P2|calibration\endcsname{297}
\expandafter\def\csname cvd@g3.2|b1|TPR_calibrated|audioseal_base|P2|calibration\endcsname{300}
\expandafter\def\csname cv@g3.2|b1|TPR_calibrated|audioseal_base|P3+A|appraisal\endcsname{0.573}
\expandafter\def\csname cvlo@g3.2|b1|TPR_calibrated|audioseal_base|P3+A|appraisal\endcsname{50.3}
\expandafter\def\csname cvhi@g3.2|b1|TPR_calibrated|audioseal_base|P3+A|appraisal\endcsname{64.0}
\expandafter\def\csname cvn@g3.2|b1|TPR_calibrated|audioseal_base|P3+A|appraisal\endcsname{172}
\expandafter\def\csname cvd@g3.2|b1|TPR_calibrated|audioseal_base|P3+A|appraisal\endcsname{300}
\expandafter\def\csname cv@g3.2|b1|TPR_calibrated|audioseal_base|P3+A|calibration\endcsname{0.647}
\expandafter\def\csname cvlo@g3.2|b1|TPR_calibrated|audioseal_base|P3+A|calibration\endcsname{58.5}
\expandafter\def\csname cvhi@g3.2|b1|TPR_calibrated|audioseal_base|P3+A|calibration\endcsname{71.1}
\expandafter\def\csname cvn@g3.2|b1|TPR_calibrated|audioseal_base|P3+A|calibration\endcsname{194}
\expandafter\def\csname cvd@g3.2|b1|TPR_calibrated|audioseal_base|P3+A|calibration\endcsname{300}
\expandafter\def\csname cv@g3.2|b1|TPR_calibrated|audioseal_base|P3|appraisal\endcsname{0.987}
\expandafter\def\csname cvlo@g3.2|b1|TPR_calibrated|audioseal_base|P3|appraisal\endcsname{96.2}
\expandafter\def\csname cvhi@g3.2|b1|TPR_calibrated|audioseal_base|P3|appraisal\endcsname{100.0}
\expandafter\def\csname cvn@g3.2|b1|TPR_calibrated|audioseal_base|P3|appraisal\endcsname{296}
\expandafter\def\csname cvd@g3.2|b1|TPR_calibrated|audioseal_base|P3|appraisal\endcsname{300}
\expandafter\def\csname cv@g3.2|b1|TPR_calibrated|audioseal_base|P3|calibration\endcsname{0.997}
\expandafter\def\csname cvlo@g3.2|b1|TPR_calibrated|audioseal_base|P3|calibration\endcsname{99.0}
\expandafter\def\csname cvhi@g3.2|b1|TPR_calibrated|audioseal_base|P3|calibration\endcsname{100.0}
\expandafter\def\csname cvn@g3.2|b1|TPR_calibrated|audioseal_base|P3|calibration\endcsname{299}
\expandafter\def\csname cvd@g3.2|b1|TPR_calibrated|audioseal_base|P3|calibration\endcsname{300}
\expandafter\def\csname cv@g3.2|b1|TPR_calibrated|audioseal_base|P4a+A|appraisal\endcsname{0.02}
\expandafter\def\csname cvlo@g3.2|b1|TPR_calibrated|audioseal_base|P4a+A|appraisal\endcsname{0.3}
\expandafter\def\csname cvhi@g3.2|b1|TPR_calibrated|audioseal_base|P4a+A|appraisal\endcsname{4.0}
\expandafter\def\csname cvn@g3.2|b1|TPR_calibrated|audioseal_base|P4a+A|appraisal\endcsname{6}
\expandafter\def\csname cvd@g3.2|b1|TPR_calibrated|audioseal_base|P4a+A|appraisal\endcsname{300}
\expandafter\def\csname cv@g3.2|b1|TPR_calibrated|audioseal_base|P4a+A|calibration\endcsname{0.0533}
\expandafter\def\csname cvlo@g3.2|b1|TPR_calibrated|audioseal_base|P4a+A|calibration\endcsname{2.7}
\expandafter\def\csname cvhi@g3.2|b1|TPR_calibrated|audioseal_base|P4a+A|calibration\endcsname{8.3}
\expandafter\def\csname cvn@g3.2|b1|TPR_calibrated|audioseal_base|P4a+A|calibration\endcsname{16}
\expandafter\def\csname cvd@g3.2|b1|TPR_calibrated|audioseal_base|P4a+A|calibration\endcsname{300}
\expandafter\def\csname cv@g3.2|b1|TPR_calibrated|audioseal_base|P4a|appraisal\endcsname{0.427}
\expandafter\def\csname cvlo@g3.2|b1|TPR_calibrated|audioseal_base|P4a|appraisal\endcsname{36.2}
\expandafter\def\csname cvhi@g3.2|b1|TPR_calibrated|audioseal_base|P4a|appraisal\endcsname{49.0}
\expandafter\def\csname cvn@g3.2|b1|TPR_calibrated|audioseal_base|P4a|appraisal\endcsname{128}
\expandafter\def\csname cvd@g3.2|b1|TPR_calibrated|audioseal_base|P4a|appraisal\endcsname{300}
\expandafter\def\csname cv@g3.2|b1|TPR_calibrated|audioseal_base|P4a|calibration\endcsname{0.463}
\expandafter\def\csname cvlo@g3.2|b1|TPR_calibrated|audioseal_base|P4a|calibration\endcsname{38.7}
\expandafter\def\csname cvhi@g3.2|b1|TPR_calibrated|audioseal_base|P4a|calibration\endcsname{53.7}
\expandafter\def\csname cvn@g3.2|b1|TPR_calibrated|audioseal_base|P4a|calibration\endcsname{139}
\expandafter\def\csname cvd@g3.2|b1|TPR_calibrated|audioseal_base|P4a|calibration\endcsname{300}
\expandafter\def\csname cv@g3.2|b1|TPR_calibrated|aware_tol9|C0|appraisal\endcsname{1}
\expandafter\def\csname cvlo@g3.2|b1|TPR_calibrated|aware_tol9|C0|appraisal\endcsname{100.0}
\expandafter\def\csname cvhi@g3.2|b1|TPR_calibrated|aware_tol9|C0|appraisal\endcsname{100.0}
\expandafter\def\csname cvn@g3.2|b1|TPR_calibrated|aware_tol9|C0|appraisal\endcsname{300}
\expandafter\def\csname cvd@g3.2|b1|TPR_calibrated|aware_tol9|C0|appraisal\endcsname{300}
\expandafter\def\csname cv@g3.2|b1|TPR_calibrated|aware_tol9|C0|calibration\endcsname{1}
\expandafter\def\csname cvlo@g3.2|b1|TPR_calibrated|aware_tol9|C0|calibration\endcsname{100.0}
\expandafter\def\csname cvhi@g3.2|b1|TPR_calibrated|aware_tol9|C0|calibration\endcsname{100.0}
\expandafter\def\csname cvn@g3.2|b1|TPR_calibrated|aware_tol9|C0|calibration\endcsname{300}
\expandafter\def\csname cvd@g3.2|b1|TPR_calibrated|aware_tol9|C0|calibration\endcsname{300}
\expandafter\def\csname cv@g3.2|b1|TPR_calibrated|aware_tol9|P1+A|appraisal\endcsname{0.233}
\expandafter\def\csname cvlo@g3.2|b1|TPR_calibrated|aware_tol9|P1+A|appraisal\endcsname{18.1}
\expandafter\def\csname cvhi@g3.2|b1|TPR_calibrated|aware_tol9|P1+A|appraisal\endcsname{28.5}
\expandafter\def\csname cvn@g3.2|b1|TPR_calibrated|aware_tol9|P1+A|appraisal\endcsname{70}
\expandafter\def\csname cvd@g3.2|b1|TPR_calibrated|aware_tol9|P1+A|appraisal\endcsname{300}
\expandafter\def\csname cv@g3.2|b1|TPR_calibrated|aware_tol9|P1+A|calibration\endcsname{0.24}
\expandafter\def\csname cvlo@g3.2|b1|TPR_calibrated|aware_tol9|P1+A|calibration\endcsname{18.6}
\expandafter\def\csname cvhi@g3.2|b1|TPR_calibrated|aware_tol9|P1+A|calibration\endcsname{29.7}
\expandafter\def\csname cvn@g3.2|b1|TPR_calibrated|aware_tol9|P1+A|calibration\endcsname{72}
\expandafter\def\csname cvd@g3.2|b1|TPR_calibrated|aware_tol9|P1+A|calibration\endcsname{300}
\expandafter\def\csname cv@g3.2|b1|TPR_calibrated|aware_tol9|P1|appraisal\endcsname{0.36}
\expandafter\def\csname cvlo@g3.2|b1|TPR_calibrated|aware_tol9|P1|appraisal\endcsname{30.3}
\expandafter\def\csname cvhi@g3.2|b1|TPR_calibrated|aware_tol9|P1|appraisal\endcsname{41.9}
\expandafter\def\csname cvn@g3.2|b1|TPR_calibrated|aware_tol9|P1|appraisal\endcsname{108}
\expandafter\def\csname cvd@g3.2|b1|TPR_calibrated|aware_tol9|P1|appraisal\endcsname{300}
\expandafter\def\csname cv@g3.2|b1|TPR_calibrated|aware_tol9|P1|calibration\endcsname{0.363}
\expandafter\def\csname cvlo@g3.2|b1|TPR_calibrated|aware_tol9|P1|calibration\endcsname{30.5}
\expandafter\def\csname cvhi@g3.2|b1|TPR_calibrated|aware_tol9|P1|calibration\endcsname{42.0}
\expandafter\def\csname cvn@g3.2|b1|TPR_calibrated|aware_tol9|P1|calibration\endcsname{109}
\expandafter\def\csname cvd@g3.2|b1|TPR_calibrated|aware_tol9|P1|calibration\endcsname{300}
\expandafter\def\csname cv@g3.2|b1|TPR_calibrated|aware_tol9|P2+A|appraisal\endcsname{0.16}
\expandafter\def\csname cvlo@g3.2|b1|TPR_calibrated|aware_tol9|P2+A|appraisal\endcsname{11.3}
\expandafter\def\csname cvhi@g3.2|b1|TPR_calibrated|aware_tol9|P2+A|appraisal\endcsname{20.9}
\expandafter\def\csname cvn@g3.2|b1|TPR_calibrated|aware_tol9|P2+A|appraisal\endcsname{48}
\expandafter\def\csname cvd@g3.2|b1|TPR_calibrated|aware_tol9|P2+A|appraisal\endcsname{300}
\expandafter\def\csname cv@g3.2|b1|TPR_calibrated|aware_tol9|P2+A|calibration\endcsname{0.163}
\expandafter\def\csname cvlo@g3.2|b1|TPR_calibrated|aware_tol9|P2+A|calibration\endcsname{11.8}
\expandafter\def\csname cvhi@g3.2|b1|TPR_calibrated|aware_tol9|P2+A|calibration\endcsname{21.0}
\expandafter\def\csname cvn@g3.2|b1|TPR_calibrated|aware_tol9|P2+A|calibration\endcsname{49}
\expandafter\def\csname cvd@g3.2|b1|TPR_calibrated|aware_tol9|P2+A|calibration\endcsname{300}
\expandafter\def\csname cv@g3.2|b1|TPR_calibrated|aware_tol9|P2|appraisal\endcsname{0.247}
\expandafter\def\csname cvlo@g3.2|b1|TPR_calibrated|aware_tol9|P2|appraisal\endcsname{18.9}
\expandafter\def\csname cvhi@g3.2|b1|TPR_calibrated|aware_tol9|P2|appraisal\endcsname{30.5}
\expandafter\def\csname cvn@g3.2|b1|TPR_calibrated|aware_tol9|P2|appraisal\endcsname{74}
\expandafter\def\csname cvd@g3.2|b1|TPR_calibrated|aware_tol9|P2|appraisal\endcsname{300}
\expandafter\def\csname cv@g3.2|b1|TPR_calibrated|aware_tol9|P2|calibration\endcsname{0.223}
\expandafter\def\csname cvlo@g3.2|b1|TPR_calibrated|aware_tol9|P2|calibration\endcsname{17.1}
\expandafter\def\csname cvhi@g3.2|b1|TPR_calibrated|aware_tol9|P2|calibration\endcsname{27.6}
\expandafter\def\csname cvn@g3.2|b1|TPR_calibrated|aware_tol9|P2|calibration\endcsname{67}
\expandafter\def\csname cvd@g3.2|b1|TPR_calibrated|aware_tol9|P2|calibration\endcsname{300}
\expandafter\def\csname cv@g3.2|b1|TPR_calibrated|aware_tol9|P3+A|appraisal\endcsname{0.153}
\expandafter\def\csname cvlo@g3.2|b1|TPR_calibrated|aware_tol9|P3+A|appraisal\endcsname{10.7}
\expandafter\def\csname cvhi@g3.2|b1|TPR_calibrated|aware_tol9|P3+A|appraisal\endcsname{19.9}
\expandafter\def\csname cvn@g3.2|b1|TPR_calibrated|aware_tol9|P3+A|appraisal\endcsname{46}
\expandafter\def\csname cvd@g3.2|b1|TPR_calibrated|aware_tol9|P3+A|appraisal\endcsname{300}
\expandafter\def\csname cv@g3.2|b1|TPR_calibrated|aware_tol9|P3+A|calibration\endcsname{0.153}
\expandafter\def\csname cvlo@g3.2|b1|TPR_calibrated|aware_tol9|P3+A|calibration\endcsname{11.1}
\expandafter\def\csname cvhi@g3.2|b1|TPR_calibrated|aware_tol9|P3+A|calibration\endcsname{19.7}
\expandafter\def\csname cvn@g3.2|b1|TPR_calibrated|aware_tol9|P3+A|calibration\endcsname{46}
\expandafter\def\csname cvd@g3.2|b1|TPR_calibrated|aware_tol9|P3+A|calibration\endcsname{300}
\expandafter\def\csname cv@g3.2|b1|TPR_calibrated|aware_tol9|P3|appraisal\endcsname{0.24}
\expandafter\def\csname cvlo@g3.2|b1|TPR_calibrated|aware_tol9|P3|appraisal\endcsname{18.2}
\expandafter\def\csname cvhi@g3.2|b1|TPR_calibrated|aware_tol9|P3|appraisal\endcsname{29.5}
\expandafter\def\csname cvn@g3.2|b1|TPR_calibrated|aware_tol9|P3|appraisal\endcsname{72}
\expandafter\def\csname cvd@g3.2|b1|TPR_calibrated|aware_tol9|P3|appraisal\endcsname{300}
\expandafter\def\csname cv@g3.2|b1|TPR_calibrated|aware_tol9|P3|calibration\endcsname{0.22}
\expandafter\def\csname cvlo@g3.2|b1|TPR_calibrated|aware_tol9|P3|calibration\endcsname{16.7}
\expandafter\def\csname cvhi@g3.2|b1|TPR_calibrated|aware_tol9|P3|calibration\endcsname{27.4}
\expandafter\def\csname cvn@g3.2|b1|TPR_calibrated|aware_tol9|P3|calibration\endcsname{66}
\expandafter\def\csname cvd@g3.2|b1|TPR_calibrated|aware_tol9|P3|calibration\endcsname{300}
\expandafter\def\csname cv@g3.2|b1|TPR_calibrated|aware_tol9|P4a+A|appraisal\endcsname{0}
\expandafter\def\csname cvlo@g3.2|b1|TPR_calibrated|aware_tol9|P4a+A|appraisal\endcsname{0.0}
\expandafter\def\csname cvhi@g3.2|b1|TPR_calibrated|aware_tol9|P4a+A|appraisal\endcsname{0.0}
\expandafter\def\csname cvn@g3.2|b1|TPR_calibrated|aware_tol9|P4a+A|appraisal\endcsname{0}
\expandafter\def\csname cvd@g3.2|b1|TPR_calibrated|aware_tol9|P4a+A|appraisal\endcsname{300}
\expandafter\def\csname cv@g3.2|b1|TPR_calibrated|aware_tol9|P4a+A|calibration\endcsname{0.0033}
\expandafter\def\csname cvlo@g3.2|b1|TPR_calibrated|aware_tol9|P4a+A|calibration\endcsname{0.0}
\expandafter\def\csname cvhi@g3.2|b1|TPR_calibrated|aware_tol9|P4a+A|calibration\endcsname{1.0}
\expandafter\def\csname cvn@g3.2|b1|TPR_calibrated|aware_tol9|P4a+A|calibration\endcsname{1}
\expandafter\def\csname cvd@g3.2|b1|TPR_calibrated|aware_tol9|P4a+A|calibration\endcsname{300}
\expandafter\def\csname cv@g3.2|b1|TPR_calibrated|aware_tol9|P4a|appraisal\endcsname{0.0067}
\expandafter\def\csname cvlo@g3.2|b1|TPR_calibrated|aware_tol9|P4a|appraisal\endcsname{0.0}
\expandafter\def\csname cvhi@g3.2|b1|TPR_calibrated|aware_tol9|P4a|appraisal\endcsname{1.7}
\expandafter\def\csname cvn@g3.2|b1|TPR_calibrated|aware_tol9|P4a|appraisal\endcsname{2}
\expandafter\def\csname cvd@g3.2|b1|TPR_calibrated|aware_tol9|P4a|appraisal\endcsname{300}
\expandafter\def\csname cv@g3.2|b1|TPR_calibrated|aware_tol9|P4a|calibration\endcsname{0.0233}
\expandafter\def\csname cvlo@g3.2|b1|TPR_calibrated|aware_tol9|P4a|calibration\endcsname{0.7}
\expandafter\def\csname cvhi@g3.2|b1|TPR_calibrated|aware_tol9|P4a|calibration\endcsname{4.0}
\expandafter\def\csname cvn@g3.2|b1|TPR_calibrated|aware_tol9|P4a|calibration\endcsname{7}
\expandafter\def\csname cvd@g3.2|b1|TPR_calibrated|aware_tol9|P4a|calibration\endcsname{300}
\expandafter\def\csname cv@g3.2|b1|TPR_calibrated|perth|C0|appraisal\endcsname{0.993}
\expandafter\def\csname cvlo@g3.2|b1|TPR_calibrated|perth|C0|appraisal\endcsname{98.3}
\expandafter\def\csname cvhi@g3.2|b1|TPR_calibrated|perth|C0|appraisal\endcsname{100.0}
\expandafter\def\csname cvn@g3.2|b1|TPR_calibrated|perth|C0|appraisal\endcsname{298}
\expandafter\def\csname cvd@g3.2|b1|TPR_calibrated|perth|C0|appraisal\endcsname{300}
\expandafter\def\csname cv@g3.2|b1|TPR_calibrated|perth|C0|calibration\endcsname{1}
\expandafter\def\csname cvlo@g3.2|b1|TPR_calibrated|perth|C0|calibration\endcsname{100.0}
\expandafter\def\csname cvhi@g3.2|b1|TPR_calibrated|perth|C0|calibration\endcsname{100.0}
\expandafter\def\csname cvn@g3.2|b1|TPR_calibrated|perth|C0|calibration\endcsname{300}
\expandafter\def\csname cvd@g3.2|b1|TPR_calibrated|perth|C0|calibration\endcsname{300}
\expandafter\def\csname cv@g3.2|b1|TPR_calibrated|perth|C1b|appraisal\endcsname{0.94}
\expandafter\def\csname cvlo@g3.2|b1|TPR_calibrated|perth|C1b|appraisal\endcsname{89.3}
\expandafter\def\csname cvhi@g3.2|b1|TPR_calibrated|perth|C1b|appraisal\endcsname{97.7}
\expandafter\def\csname cvn@g3.2|b1|TPR_calibrated|perth|C1b|appraisal\endcsname{282}
\expandafter\def\csname cvd@g3.2|b1|TPR_calibrated|perth|C1b|appraisal\endcsname{300}
\expandafter\def\csname cv@g3.2|b1|TPR_calibrated|perth|C1b|calibration\endcsname{0.993}
\expandafter\def\csname cvlo@g3.2|b1|TPR_calibrated|perth|C1b|calibration\endcsname{98.3}
\expandafter\def\csname cvhi@g3.2|b1|TPR_calibrated|perth|C1b|calibration\endcsname{100.0}
\expandafter\def\csname cvn@g3.2|b1|TPR_calibrated|perth|C1b|calibration\endcsname{298}
\expandafter\def\csname cvd@g3.2|b1|TPR_calibrated|perth|C1b|calibration\endcsname{300}
\expandafter\def\csname cv@g3.2|b1|TPR_calibrated|perth|P1+A|appraisal\endcsname{0.84}
\expandafter\def\csname cvlo@g3.2|b1|TPR_calibrated|perth|P1+A|appraisal\endcsname{78.2}
\expandafter\def\csname cvhi@g3.2|b1|TPR_calibrated|perth|P1+A|appraisal\endcsname{89.3}
\expandafter\def\csname cvn@g3.2|b1|TPR_calibrated|perth|P1+A|appraisal\endcsname{252}
\expandafter\def\csname cvd@g3.2|b1|TPR_calibrated|perth|P1+A|appraisal\endcsname{300}
\expandafter\def\csname cv@g3.2|b1|TPR_calibrated|perth|P1+A|calibration\endcsname{0.88}
\expandafter\def\csname cvlo@g3.2|b1|TPR_calibrated|perth|P1+A|calibration\endcsname{82.7}
\expandafter\def\csname cvhi@g3.2|b1|TPR_calibrated|perth|P1+A|calibration\endcsname{92.7}
\expandafter\def\csname cvn@g3.2|b1|TPR_calibrated|perth|P1+A|calibration\endcsname{264}
\expandafter\def\csname cvd@g3.2|b1|TPR_calibrated|perth|P1+A|calibration\endcsname{300}
\expandafter\def\csname cv@g3.2|b1|TPR_calibrated|perth|P1|appraisal\endcsname{0.85}
\expandafter\def\csname cvlo@g3.2|b1|TPR_calibrated|perth|P1|appraisal\endcsname{79.9}
\expandafter\def\csname cvhi@g3.2|b1|TPR_calibrated|perth|P1|appraisal\endcsname{90.3}
\expandafter\def\csname cvn@g3.2|b1|TPR_calibrated|perth|P1|appraisal\endcsname{255}
\expandafter\def\csname cvd@g3.2|b1|TPR_calibrated|perth|P1|appraisal\endcsname{300}
\expandafter\def\csname cv@g3.2|b1|TPR_calibrated|perth|P1|calibration\endcsname{0.877}
\expandafter\def\csname cvlo@g3.2|b1|TPR_calibrated|perth|P1|calibration\endcsname{82.5}
\expandafter\def\csname cvhi@g3.2|b1|TPR_calibrated|perth|P1|calibration\endcsname{92.4}
\expandafter\def\csname cvn@g3.2|b1|TPR_calibrated|perth|P1|calibration\endcsname{263}
\expandafter\def\csname cvd@g3.2|b1|TPR_calibrated|perth|P1|calibration\endcsname{300}
\expandafter\def\csname cv@g3.2|b1|TPR_calibrated|perth|P2+A|appraisal\endcsname{0.8}
\expandafter\def\csname cvlo@g3.2|b1|TPR_calibrated|perth|P2+A|appraisal\endcsname{73.0}
\expandafter\def\csname cvhi@g3.2|b1|TPR_calibrated|perth|P2+A|appraisal\endcsname{86.4}
\expandafter\def\csname cvn@g3.2|b1|TPR_calibrated|perth|P2+A|appraisal\endcsname{240}
\expandafter\def\csname cvd@g3.2|b1|TPR_calibrated|perth|P2+A|appraisal\endcsname{300}
\expandafter\def\csname cv@g3.2|b1|TPR_calibrated|perth|P2+A|calibration\endcsname{0.823}
\expandafter\def\csname cvlo@g3.2|b1|TPR_calibrated|perth|P2+A|calibration\endcsname{77.1}
\expandafter\def\csname cvhi@g3.2|b1|TPR_calibrated|perth|P2+A|calibration\endcsname{87.2}
\expandafter\def\csname cvn@g3.2|b1|TPR_calibrated|perth|P2+A|calibration\endcsname{247}
\expandafter\def\csname cvd@g3.2|b1|TPR_calibrated|perth|P2+A|calibration\endcsname{300}
\expandafter\def\csname cv@g3.2|b1|TPR_calibrated|perth|P2|appraisal\endcsname{0.88}
\expandafter\def\csname cvlo@g3.2|b1|TPR_calibrated|perth|P2|appraisal\endcsname{83.6}
\expandafter\def\csname cvhi@g3.2|b1|TPR_calibrated|perth|P2|appraisal\endcsname{92.0}
\expandafter\def\csname cvn@g3.2|b1|TPR_calibrated|perth|P2|appraisal\endcsname{264}
\expandafter\def\csname cvd@g3.2|b1|TPR_calibrated|perth|P2|appraisal\endcsname{300}
\expandafter\def\csname cv@g3.2|b1|TPR_calibrated|perth|P2|calibration\endcsname{0.883}
\expandafter\def\csname cvlo@g3.2|b1|TPR_calibrated|perth|P2|calibration\endcsname{83.6}
\expandafter\def\csname cvhi@g3.2|b1|TPR_calibrated|perth|P2|calibration\endcsname{92.7}
\expandafter\def\csname cvn@g3.2|b1|TPR_calibrated|perth|P2|calibration\endcsname{265}
\expandafter\def\csname cvd@g3.2|b1|TPR_calibrated|perth|P2|calibration\endcsname{300}
\expandafter\def\csname cv@g3.2|b1|TPR_calibrated|perth|P3+A|appraisal\endcsname{0.563}
\expandafter\def\csname cvlo@g3.2|b1|TPR_calibrated|perth|P3+A|appraisal\endcsname{48.0}
\expandafter\def\csname cvhi@g3.2|b1|TPR_calibrated|perth|P3+A|appraisal\endcsname{64.8}
\expandafter\def\csname cvn@g3.2|b1|TPR_calibrated|perth|P3+A|appraisal\endcsname{169}
\expandafter\def\csname cvd@g3.2|b1|TPR_calibrated|perth|P3+A|appraisal\endcsname{300}
\expandafter\def\csname cv@g3.2|b1|TPR_calibrated|perth|P3+A|calibration\endcsname{0.63}
\expandafter\def\csname cvlo@g3.2|b1|TPR_calibrated|perth|P3+A|calibration\endcsname{55.5}
\expandafter\def\csname cvhi@g3.2|b1|TPR_calibrated|perth|P3+A|calibration\endcsname{70.2}
\expandafter\def\csname cvn@g3.2|b1|TPR_calibrated|perth|P3+A|calibration\endcsname{189}
\expandafter\def\csname cvd@g3.2|b1|TPR_calibrated|perth|P3+A|calibration\endcsname{300}
\expandafter\def\csname cv@g3.2|b1|TPR_calibrated|perth|P3|appraisal\endcsname{0.743}
\expandafter\def\csname cvlo@g3.2|b1|TPR_calibrated|perth|P3|appraisal\endcsname{67.0}
\expandafter\def\csname cvhi@g3.2|b1|TPR_calibrated|perth|P3|appraisal\endcsname{81.2}
\expandafter\def\csname cvn@g3.2|b1|TPR_calibrated|perth|P3|appraisal\endcsname{223}
\expandafter\def\csname cvd@g3.2|b1|TPR_calibrated|perth|P3|appraisal\endcsname{300}
\expandafter\def\csname cv@g3.2|b1|TPR_calibrated|perth|P3|calibration\endcsname{0.777}
\expandafter\def\csname cvlo@g3.2|b1|TPR_calibrated|perth|P3|calibration\endcsname{70.7}
\expandafter\def\csname cvhi@g3.2|b1|TPR_calibrated|perth|P3|calibration\endcsname{84.3}
\expandafter\def\csname cvn@g3.2|b1|TPR_calibrated|perth|P3|calibration\endcsname{233}
\expandafter\def\csname cvd@g3.2|b1|TPR_calibrated|perth|P3|calibration\endcsname{300}
\expandafter\def\csname cv@g3.2|b1|TPR_calibrated|perth|P4a+A|appraisal\endcsname{0.227}
\expandafter\def\csname cvlo@g3.2|b1|TPR_calibrated|perth|P4a+A|appraisal\endcsname{15.6}
\expandafter\def\csname cvhi@g3.2|b1|TPR_calibrated|perth|P4a+A|appraisal\endcsname{29.7}
\expandafter\def\csname cvn@g3.2|b1|TPR_calibrated|perth|P4a+A|appraisal\endcsname{68}
\expandafter\def\csname cvd@g3.2|b1|TPR_calibrated|perth|P4a+A|appraisal\endcsname{300}
\expandafter\def\csname cv@g3.2|b1|TPR_calibrated|perth|P4a+A|calibration\endcsname{0.257}
\expandafter\def\csname cvlo@g3.2|b1|TPR_calibrated|perth|P4a+A|calibration\endcsname{18.9}
\expandafter\def\csname cvhi@g3.2|b1|TPR_calibrated|perth|P4a+A|calibration\endcsname{32.7}
\expandafter\def\csname cvn@g3.2|b1|TPR_calibrated|perth|P4a+A|calibration\endcsname{77}
\expandafter\def\csname cvd@g3.2|b1|TPR_calibrated|perth|P4a+A|calibration\endcsname{300}
\expandafter\def\csname cv@g3.2|b1|TPR_calibrated|perth|P4a|appraisal\endcsname{0.443}
\expandafter\def\csname cvlo@g3.2|b1|TPR_calibrated|perth|P4a|appraisal\endcsname{35.1}
\expandafter\def\csname cvhi@g3.2|b1|TPR_calibrated|perth|P4a|appraisal\endcsname{53.3}
\expandafter\def\csname cvn@g3.2|b1|TPR_calibrated|perth|P4a|appraisal\endcsname{133}
\expandafter\def\csname cvd@g3.2|b1|TPR_calibrated|perth|P4a|appraisal\endcsname{300}
\expandafter\def\csname cv@g3.2|b1|TPR_calibrated|perth|P4a|calibration\endcsname{0.453}
\expandafter\def\csname cvlo@g3.2|b1|TPR_calibrated|perth|P4a|calibration\endcsname{37.4}
\expandafter\def\csname cvhi@g3.2|b1|TPR_calibrated|perth|P4a|calibration\endcsname{53.2}
\expandafter\def\csname cvn@g3.2|b1|TPR_calibrated|perth|P4a|calibration\endcsname{136}
\expandafter\def\csname cvd@g3.2|b1|TPR_calibrated|perth|P4a|calibration\endcsname{300}
\expandafter\def\csname cv@g3.2|b1|TPR_default_or|audioseal_base|C0|appraisal\endcsname{1}
\expandafter\def\csname cvlo@g3.2|b1|TPR_default_or|audioseal_base|C0|appraisal\endcsname{100.0}
\expandafter\def\csname cvhi@g3.2|b1|TPR_default_or|audioseal_base|C0|appraisal\endcsname{100.0}
\expandafter\def\csname cvn@g3.2|b1|TPR_default_or|audioseal_base|C0|appraisal\endcsname{300}
\expandafter\def\csname cvd@g3.2|b1|TPR_default_or|audioseal_base|C0|appraisal\endcsname{300}
\expandafter\def\csname cv@g3.2|b1|TPR_default_or|audioseal_base|C0|calibration\endcsname{1}
\expandafter\def\csname cvlo@g3.2|b1|TPR_default_or|audioseal_base|C0|calibration\endcsname{100.0}
\expandafter\def\csname cvhi@g3.2|b1|TPR_default_or|audioseal_base|C0|calibration\endcsname{100.0}
\expandafter\def\csname cvn@g3.2|b1|TPR_default_or|audioseal_base|C0|calibration\endcsname{300}
\expandafter\def\csname cvd@g3.2|b1|TPR_default_or|audioseal_base|C0|calibration\endcsname{300}
\expandafter\def\csname cv@g3.2|b1|TPR_default_or|audioseal_base|C1b|appraisal\endcsname{1}
\expandafter\def\csname cvlo@g3.2|b1|TPR_default_or|audioseal_base|C1b|appraisal\endcsname{100.0}
\expandafter\def\csname cvhi@g3.2|b1|TPR_default_or|audioseal_base|C1b|appraisal\endcsname{100.0}
\expandafter\def\csname cvn@g3.2|b1|TPR_default_or|audioseal_base|C1b|appraisal\endcsname{300}
\expandafter\def\csname cvd@g3.2|b1|TPR_default_or|audioseal_base|C1b|appraisal\endcsname{300}
\expandafter\def\csname cv@g3.2|b1|TPR_default_or|audioseal_base|C1b|calibration\endcsname{1}
\expandafter\def\csname cvlo@g3.2|b1|TPR_default_or|audioseal_base|C1b|calibration\endcsname{100.0}
\expandafter\def\csname cvhi@g3.2|b1|TPR_default_or|audioseal_base|C1b|calibration\endcsname{100.0}
\expandafter\def\csname cvn@g3.2|b1|TPR_default_or|audioseal_base|C1b|calibration\endcsname{300}
\expandafter\def\csname cvd@g3.2|b1|TPR_default_or|audioseal_base|C1b|calibration\endcsname{300}
\expandafter\def\csname cv@g3.2|b1|TPR_default_or|audioseal_base|P1+A|appraisal\endcsname{0.157}
\expandafter\def\csname cvlo@g3.2|b1|TPR_default_or|audioseal_base|P1+A|appraisal\endcsname{11.4}
\expandafter\def\csname cvhi@g3.2|b1|TPR_default_or|audioseal_base|P1+A|appraisal\endcsname{20.4}
\expandafter\def\csname cvn@g3.2|b1|TPR_default_or|audioseal_base|P1+A|appraisal\endcsname{47}
\expandafter\def\csname cvd@g3.2|b1|TPR_default_or|audioseal_base|P1+A|appraisal\endcsname{300}
\expandafter\def\csname cv@g3.2|b1|TPR_default_or|audioseal_base|P1+A|calibration\endcsname{0.177}
\expandafter\def\csname cvlo@g3.2|b1|TPR_default_or|audioseal_base|P1+A|calibration\endcsname{12.5}
\expandafter\def\csname cvhi@g3.2|b1|TPR_default_or|audioseal_base|P1+A|calibration\endcsname{22.8}
\expandafter\def\csname cvn@g3.2|b1|TPR_default_or|audioseal_base|P1+A|calibration\endcsname{53}
\expandafter\def\csname cvd@g3.2|b1|TPR_default_or|audioseal_base|P1+A|calibration\endcsname{300}
\expandafter\def\csname cv@g3.2|b1|TPR_default_or|audioseal_base|P1|appraisal\endcsname{0.9}
\expandafter\def\csname cvlo@g3.2|b1|TPR_default_or|audioseal_base|P1|appraisal\endcsname{86.1}
\expandafter\def\csname cvhi@g3.2|b1|TPR_default_or|audioseal_base|P1|appraisal\endcsname{93.6}
\expandafter\def\csname cvn@g3.2|b1|TPR_default_or|audioseal_base|P1|appraisal\endcsname{270}
\expandafter\def\csname cvd@g3.2|b1|TPR_default_or|audioseal_base|P1|appraisal\endcsname{300}
\expandafter\def\csname cv@g3.2|b1|TPR_default_or|audioseal_base|P1|calibration\endcsname{0.92}
\expandafter\def\csname cvlo@g3.2|b1|TPR_default_or|audioseal_base|P1|calibration\endcsname{89.0}
\expandafter\def\csname cvhi@g3.2|b1|TPR_default_or|audioseal_base|P1|calibration\endcsname{94.7}
\expandafter\def\csname cvn@g3.2|b1|TPR_default_or|audioseal_base|P1|calibration\endcsname{276}
\expandafter\def\csname cvd@g3.2|b1|TPR_default_or|audioseal_base|P1|calibration\endcsname{300}
\expandafter\def\csname cv@g3.2|b1|TPR_default_or|audioseal_base|P2+A|appraisal\endcsname{0.0533}
\expandafter\def\csname cvlo@g3.2|b1|TPR_default_or|audioseal_base|P2+A|appraisal\endcsname{2.7}
\expandafter\def\csname cvhi@g3.2|b1|TPR_default_or|audioseal_base|P2+A|appraisal\endcsname{8.4}
\expandafter\def\csname cvn@g3.2|b1|TPR_default_or|audioseal_base|P2+A|appraisal\endcsname{16}
\expandafter\def\csname cvd@g3.2|b1|TPR_default_or|audioseal_base|P2+A|appraisal\endcsname{300}
\expandafter\def\csname cv@g3.2|b1|TPR_default_or|audioseal_base|P2+A|calibration\endcsname{0.0667}
\expandafter\def\csname cvlo@g3.2|b1|TPR_default_or|audioseal_base|P2+A|calibration\endcsname{3.3}
\expandafter\def\csname cvhi@g3.2|b1|TPR_default_or|audioseal_base|P2+A|calibration\endcsname{10.8}
\expandafter\def\csname cvn@g3.2|b1|TPR_default_or|audioseal_base|P2+A|calibration\endcsname{20}
\expandafter\def\csname cvd@g3.2|b1|TPR_default_or|audioseal_base|P2+A|calibration\endcsname{300}
\expandafter\def\csname cv@g3.2|b1|TPR_default_or|audioseal_base|P2|appraisal\endcsname{0.617}
\expandafter\def\csname cvlo@g3.2|b1|TPR_default_or|audioseal_base|P2|appraisal\endcsname{55.0}
\expandafter\def\csname cvhi@g3.2|b1|TPR_default_or|audioseal_base|P2|appraisal\endcsname{67.9}
\expandafter\def\csname cvn@g3.2|b1|TPR_default_or|audioseal_base|P2|appraisal\endcsname{185}
\expandafter\def\csname cvd@g3.2|b1|TPR_default_or|audioseal_base|P2|appraisal\endcsname{300}
\expandafter\def\csname cv@g3.2|b1|TPR_default_or|audioseal_base|P2|calibration\endcsname{0.647}
\expandafter\def\csname cvlo@g3.2|b1|TPR_default_or|audioseal_base|P2|calibration\endcsname{57.6}
\expandafter\def\csname cvhi@g3.2|b1|TPR_default_or|audioseal_base|P2|calibration\endcsname{71.7}
\expandafter\def\csname cvn@g3.2|b1|TPR_default_or|audioseal_base|P2|calibration\endcsname{194}
\expandafter\def\csname cvd@g3.2|b1|TPR_default_or|audioseal_base|P2|calibration\endcsname{300}
\expandafter\def\csname cv@g3.2|b1|TPR_default_or|audioseal_base|P3+A|appraisal\endcsname{0.143}
\expandafter\def\csname cvlo@g3.2|b1|TPR_default_or|audioseal_base|P3+A|appraisal\endcsname{9.9}
\expandafter\def\csname cvhi@g3.2|b1|TPR_default_or|audioseal_base|P3+A|appraisal\endcsname{19.3}
\expandafter\def\csname cvn@g3.2|b1|TPR_default_or|audioseal_base|P3+A|appraisal\endcsname{43}
\expandafter\def\csname cvd@g3.2|b1|TPR_default_or|audioseal_base|P3+A|appraisal\endcsname{300}
\expandafter\def\csname cv@g3.2|b1|TPR_default_or|audioseal_base|P3+A|calibration\endcsname{0.133}
\expandafter\def\csname cvlo@g3.2|b1|TPR_default_or|audioseal_base|P3+A|calibration\endcsname{9.3}
\expandafter\def\csname cvhi@g3.2|b1|TPR_default_or|audioseal_base|P3+A|calibration\endcsname{17.6}
\expandafter\def\csname cvn@g3.2|b1|TPR_default_or|audioseal_base|P3+A|calibration\endcsname{40}
\expandafter\def\csname cvd@g3.2|b1|TPR_default_or|audioseal_base|P3+A|calibration\endcsname{300}
\expandafter\def\csname cv@g3.2|b1|TPR_default_or|audioseal_base|P3|appraisal\endcsname{0.913}
\expandafter\def\csname cvlo@g3.2|b1|TPR_default_or|audioseal_base|P3|appraisal\endcsname{86.5}
\expandafter\def\csname cvhi@g3.2|b1|TPR_default_or|audioseal_base|P3|appraisal\endcsname{95.4}
\expandafter\def\csname cvn@g3.2|b1|TPR_default_or|audioseal_base|P3|appraisal\endcsname{274}
\expandafter\def\csname cvd@g3.2|b1|TPR_default_or|audioseal_base|P3|appraisal\endcsname{300}
\expandafter\def\csname cv@g3.2|b1|TPR_default_or|audioseal_base|P3|calibration\endcsname{0.913}
\expandafter\def\csname cvlo@g3.2|b1|TPR_default_or|audioseal_base|P3|calibration\endcsname{87.3}
\expandafter\def\csname cvhi@g3.2|b1|TPR_default_or|audioseal_base|P3|calibration\endcsname{94.7}
\expandafter\def\csname cvn@g3.2|b1|TPR_default_or|audioseal_base|P3|calibration\endcsname{274}
\expandafter\def\csname cvd@g3.2|b1|TPR_default_or|audioseal_base|P3|calibration\endcsname{300}
\expandafter\def\csname cv@g3.2|b1|TPR_default_or|audioseal_base|P4a+A|appraisal\endcsname{0}
\expandafter\def\csname cvlo@g3.2|b1|TPR_default_or|audioseal_base|P4a+A|appraisal\endcsname{0.0}
\expandafter\def\csname cvhi@g3.2|b1|TPR_default_or|audioseal_base|P4a+A|appraisal\endcsname{0.0}
\expandafter\def\csname cvn@g3.2|b1|TPR_default_or|audioseal_base|P4a+A|appraisal\endcsname{0}
\expandafter\def\csname cvd@g3.2|b1|TPR_default_or|audioseal_base|P4a+A|appraisal\endcsname{300}
\expandafter\def\csname cv@g3.2|b1|TPR_default_or|audioseal_base|P4a+A|calibration\endcsname{0}
\expandafter\def\csname cvlo@g3.2|b1|TPR_default_or|audioseal_base|P4a+A|calibration\endcsname{0.0}
\expandafter\def\csname cvhi@g3.2|b1|TPR_default_or|audioseal_base|P4a+A|calibration\endcsname{0.0}
\expandafter\def\csname cvn@g3.2|b1|TPR_default_or|audioseal_base|P4a+A|calibration\endcsname{0}
\expandafter\def\csname cvd@g3.2|b1|TPR_default_or|audioseal_base|P4a+A|calibration\endcsname{300}
\expandafter\def\csname cv@g3.2|b1|TPR_default_or|audioseal_base|P4a|appraisal\endcsname{0.0733}
\expandafter\def\csname cvlo@g3.2|b1|TPR_default_or|audioseal_base|P4a|appraisal\endcsname{4.3}
\expandafter\def\csname cvhi@g3.2|b1|TPR_default_or|audioseal_base|P4a|appraisal\endcsname{10.6}
\expandafter\def\csname cvn@g3.2|b1|TPR_default_or|audioseal_base|P4a|appraisal\endcsname{22}
\expandafter\def\csname cvd@g3.2|b1|TPR_default_or|audioseal_base|P4a|appraisal\endcsname{300}
\expandafter\def\csname cv@g3.2|b1|TPR_default_or|audioseal_base|P4a|calibration\endcsname{0.0633}
\expandafter\def\csname cvlo@g3.2|b1|TPR_default_or|audioseal_base|P4a|calibration\endcsname{3.4}
\expandafter\def\csname cvhi@g3.2|b1|TPR_default_or|audioseal_base|P4a|calibration\endcsname{9.8}
\expandafter\def\csname cvn@g3.2|b1|TPR_default_or|audioseal_base|P4a|calibration\endcsname{19}
\expandafter\def\csname cvd@g3.2|b1|TPR_default_or|audioseal_base|P4a|calibration\endcsname{300}
\expandafter\def\csname cv@g3.2|b1|TPR_default_or|aware_tol9|C0|appraisal\endcsname{1}
\expandafter\def\csname cvlo@g3.2|b1|TPR_default_or|aware_tol9|C0|appraisal\endcsname{100.0}
\expandafter\def\csname cvhi@g3.2|b1|TPR_default_or|aware_tol9|C0|appraisal\endcsname{100.0}
\expandafter\def\csname cvn@g3.2|b1|TPR_default_or|aware_tol9|C0|appraisal\endcsname{300}
\expandafter\def\csname cvd@g3.2|b1|TPR_default_or|aware_tol9|C0|appraisal\endcsname{300}
\expandafter\def\csname cv@g3.2|b1|TPR_default_or|aware_tol9|C0|calibration\endcsname{1}
\expandafter\def\csname cvlo@g3.2|b1|TPR_default_or|aware_tol9|C0|calibration\endcsname{100.0}
\expandafter\def\csname cvhi@g3.2|b1|TPR_default_or|aware_tol9|C0|calibration\endcsname{100.0}
\expandafter\def\csname cvn@g3.2|b1|TPR_default_or|aware_tol9|C0|calibration\endcsname{300}
\expandafter\def\csname cvd@g3.2|b1|TPR_default_or|aware_tol9|C0|calibration\endcsname{300}
\expandafter\def\csname cv@g3.2|b1|TPR_default_or|aware_tol9|P1+A|appraisal\endcsname{0.49}
\expandafter\def\csname cvlo@g3.2|b1|TPR_default_or|aware_tol9|P1+A|appraisal\endcsname{42.7}
\expandafter\def\csname cvhi@g3.2|b1|TPR_default_or|aware_tol9|P1+A|appraisal\endcsname{55.3}
\expandafter\def\csname cvn@g3.2|b1|TPR_default_or|aware_tol9|P1+A|appraisal\endcsname{147}
\expandafter\def\csname cvd@g3.2|b1|TPR_default_or|aware_tol9|P1+A|appraisal\endcsname{300}
\expandafter\def\csname cv@g3.2|b1|TPR_default_or|aware_tol9|P1+A|calibration\endcsname{0.473}
\expandafter\def\csname cvlo@g3.2|b1|TPR_default_or|aware_tol9|P1+A|calibration\endcsname{41.1}
\expandafter\def\csname cvhi@g3.2|b1|TPR_default_or|aware_tol9|P1+A|calibration\endcsname{53.9}
\expandafter\def\csname cvn@g3.2|b1|TPR_default_or|aware_tol9|P1+A|calibration\endcsname{142}
\expandafter\def\csname cvd@g3.2|b1|TPR_default_or|aware_tol9|P1+A|calibration\endcsname{300}
\expandafter\def\csname cv@g3.2|b1|TPR_default_or|aware_tol9|P1|appraisal\endcsname{0.53}
\expandafter\def\csname cvlo@g3.2|b1|TPR_default_or|aware_tol9|P1|appraisal\endcsname{47.2}
\expandafter\def\csname cvhi@g3.2|b1|TPR_default_or|aware_tol9|P1|appraisal\endcsname{59.1}
\expandafter\def\csname cvn@g3.2|b1|TPR_default_or|aware_tol9|P1|appraisal\endcsname{159}
\expandafter\def\csname cvd@g3.2|b1|TPR_default_or|aware_tol9|P1|appraisal\endcsname{300}
\expandafter\def\csname cv@g3.2|b1|TPR_default_or|aware_tol9|P1|calibration\endcsname{0.5}
\expandafter\def\csname cvlo@g3.2|b1|TPR_default_or|aware_tol9|P1|calibration\endcsname{43.6}
\expandafter\def\csname cvhi@g3.2|b1|TPR_default_or|aware_tol9|P1|calibration\endcsname{56.9}
\expandafter\def\csname cvn@g3.2|b1|TPR_default_or|aware_tol9|P1|calibration\endcsname{150}
\expandafter\def\csname cvd@g3.2|b1|TPR_default_or|aware_tol9|P1|calibration\endcsname{300}
\expandafter\def\csname cv@g3.2|b1|TPR_default_or|aware_tol9|P2+A|appraisal\endcsname{0.367}
\expandafter\def\csname cvlo@g3.2|b1|TPR_default_or|aware_tol9|P2+A|appraisal\endcsname{30.0}
\expandafter\def\csname cvhi@g3.2|b1|TPR_default_or|aware_tol9|P2+A|appraisal\endcsname{42.9}
\expandafter\def\csname cvn@g3.2|b1|TPR_default_or|aware_tol9|P2+A|appraisal\endcsname{110}
\expandafter\def\csname cvd@g3.2|b1|TPR_default_or|aware_tol9|P2+A|appraisal\endcsname{300}
\expandafter\def\csname cv@g3.2|b1|TPR_default_or|aware_tol9|P2+A|calibration\endcsname{0.343}
\expandafter\def\csname cvlo@g3.2|b1|TPR_default_or|aware_tol9|P2+A|calibration\endcsname{28.7}
\expandafter\def\csname cvhi@g3.2|b1|TPR_default_or|aware_tol9|P2+A|calibration\endcsname{39.7}
\expandafter\def\csname cvn@g3.2|b1|TPR_default_or|aware_tol9|P2+A|calibration\endcsname{103}
\expandafter\def\csname cvd@g3.2|b1|TPR_default_or|aware_tol9|P2+A|calibration\endcsname{300}
\expandafter\def\csname cv@g3.2|b1|TPR_default_or|aware_tol9|P2|appraisal\endcsname{0.397}
\expandafter\def\csname cvlo@g3.2|b1|TPR_default_or|aware_tol9|P2|appraisal\endcsname{33.0}
\expandafter\def\csname cvhi@g3.2|b1|TPR_default_or|aware_tol9|P2|appraisal\endcsname{46.2}
\expandafter\def\csname cvn@g3.2|b1|TPR_default_or|aware_tol9|P2|appraisal\endcsname{119}
\expandafter\def\csname cvd@g3.2|b1|TPR_default_or|aware_tol9|P2|appraisal\endcsname{300}
\expandafter\def\csname cv@g3.2|b1|TPR_default_or|aware_tol9|P2|calibration\endcsname{0.36}
\expandafter\def\csname cvlo@g3.2|b1|TPR_default_or|aware_tol9|P2|calibration\endcsname{30.2}
\expandafter\def\csname cvhi@g3.2|b1|TPR_default_or|aware_tol9|P2|calibration\endcsname{41.8}
\expandafter\def\csname cvn@g3.2|b1|TPR_default_or|aware_tol9|P2|calibration\endcsname{108}
\expandafter\def\csname cvd@g3.2|b1|TPR_default_or|aware_tol9|P2|calibration\endcsname{300}
\expandafter\def\csname cv@g3.2|b1|TPR_default_or|aware_tol9|P3+A|appraisal\endcsname{0.42}
\expandafter\def\csname cvlo@g3.2|b1|TPR_default_or|aware_tol9|P3+A|appraisal\endcsname{35.6}
\expandafter\def\csname cvhi@g3.2|b1|TPR_default_or|aware_tol9|P3+A|appraisal\endcsname{48.5}
\expandafter\def\csname cvn@g3.2|b1|TPR_default_or|aware_tol9|P3+A|appraisal\endcsname{126}
\expandafter\def\csname cvd@g3.2|b1|TPR_default_or|aware_tol9|P3+A|appraisal\endcsname{300}
\expandafter\def\csname cv@g3.2|b1|TPR_default_or|aware_tol9|P3+A|calibration\endcsname{0.387}
\expandafter\def\csname cvlo@g3.2|b1|TPR_default_or|aware_tol9|P3+A|calibration\endcsname{32.7}
\expandafter\def\csname cvhi@g3.2|b1|TPR_default_or|aware_tol9|P3+A|calibration\endcsname{44.8}
\expandafter\def\csname cvn@g3.2|b1|TPR_default_or|aware_tol9|P3+A|calibration\endcsname{116}
\expandafter\def\csname cvd@g3.2|b1|TPR_default_or|aware_tol9|P3+A|calibration\endcsname{300}
\expandafter\def\csname cv@g3.2|b1|TPR_default_or|aware_tol9|P3|appraisal\endcsname{0.417}
\expandafter\def\csname cvlo@g3.2|b1|TPR_default_or|aware_tol9|P3|appraisal\endcsname{35.5}
\expandafter\def\csname cvhi@g3.2|b1|TPR_default_or|aware_tol9|P3|appraisal\endcsname{47.7}
\expandafter\def\csname cvn@g3.2|b1|TPR_default_or|aware_tol9|P3|appraisal\endcsname{125}
\expandafter\def\csname cvd@g3.2|b1|TPR_default_or|aware_tol9|P3|appraisal\endcsname{300}
\expandafter\def\csname cv@g3.2|b1|TPR_default_or|aware_tol9|P3|calibration\endcsname{0.403}
\expandafter\def\csname cvlo@g3.2|b1|TPR_default_or|aware_tol9|P3|calibration\endcsname{34.0}
\expandafter\def\csname cvhi@g3.2|b1|TPR_default_or|aware_tol9|P3|calibration\endcsname{46.7}
\expandafter\def\csname cvn@g3.2|b1|TPR_default_or|aware_tol9|P3|calibration\endcsname{121}
\expandafter\def\csname cvd@g3.2|b1|TPR_default_or|aware_tol9|P3|calibration\endcsname{300}
\expandafter\def\csname cv@g3.2|b1|TPR_default_or|aware_tol9|P4a+A|appraisal\endcsname{0.0567}
\expandafter\def\csname cvlo@g3.2|b1|TPR_default_or|aware_tol9|P4a+A|appraisal\endcsname{2.7}
\expandafter\def\csname cvhi@g3.2|b1|TPR_default_or|aware_tol9|P4a+A|appraisal\endcsname{8.9}
\expandafter\def\csname cvn@g3.2|b1|TPR_default_or|aware_tol9|P4a+A|appraisal\endcsname{17}
\expandafter\def\csname cvd@g3.2|b1|TPR_default_or|aware_tol9|P4a+A|appraisal\endcsname{300}
\expandafter\def\csname cv@g3.2|b1|TPR_default_or|aware_tol9|P4a+A|calibration\endcsname{0.0433}
\expandafter\def\csname cvlo@g3.2|b1|TPR_default_or|aware_tol9|P4a+A|calibration\endcsname{2.3}
\expandafter\def\csname cvhi@g3.2|b1|TPR_default_or|aware_tol9|P4a+A|calibration\endcsname{6.4}
\expandafter\def\csname cvn@g3.2|b1|TPR_default_or|aware_tol9|P4a+A|calibration\endcsname{13}
\expandafter\def\csname cvd@g3.2|b1|TPR_default_or|aware_tol9|P4a+A|calibration\endcsname{300}
\expandafter\def\csname cv@g3.2|b1|TPR_default_or|aware_tol9|P4a|appraisal\endcsname{0.0633}
\expandafter\def\csname cvlo@g3.2|b1|TPR_default_or|aware_tol9|P4a|appraisal\endcsname{3.7}
\expandafter\def\csname cvhi@g3.2|b1|TPR_default_or|aware_tol9|P4a|appraisal\endcsname{9.0}
\expandafter\def\csname cvn@g3.2|b1|TPR_default_or|aware_tol9|P4a|appraisal\endcsname{19}
\expandafter\def\csname cvd@g3.2|b1|TPR_default_or|aware_tol9|P4a|appraisal\endcsname{300}
\expandafter\def\csname cv@g3.2|b1|TPR_default_or|aware_tol9|P4a|calibration\endcsname{0.0567}
\expandafter\def\csname cvlo@g3.2|b1|TPR_default_or|aware_tol9|P4a|calibration\endcsname{3.3}
\expandafter\def\csname cvhi@g3.2|b1|TPR_default_or|aware_tol9|P4a|calibration\endcsname{8.3}
\expandafter\def\csname cvn@g3.2|b1|TPR_default_or|aware_tol9|P4a|calibration\endcsname{17}
\expandafter\def\csname cvd@g3.2|b1|TPR_default_or|aware_tol9|P4a|calibration\endcsname{300}
\expandafter\def\csname cv@g3.2|b1|TPR_default_or|perth|C0|appraisal\endcsname{0.997}
\expandafter\def\csname cvlo@g3.2|b1|TPR_default_or|perth|C0|appraisal\endcsname{99.0}
\expandafter\def\csname cvhi@g3.2|b1|TPR_default_or|perth|C0|appraisal\endcsname{100.0}
\expandafter\def\csname cvn@g3.2|b1|TPR_default_or|perth|C0|appraisal\endcsname{299}
\expandafter\def\csname cvd@g3.2|b1|TPR_default_or|perth|C0|appraisal\endcsname{300}
\expandafter\def\csname cv@g3.2|b1|TPR_default_or|perth|C0|calibration\endcsname{1}
\expandafter\def\csname cvlo@g3.2|b1|TPR_default_or|perth|C0|calibration\endcsname{100.0}
\expandafter\def\csname cvhi@g3.2|b1|TPR_default_or|perth|C0|calibration\endcsname{100.0}
\expandafter\def\csname cvn@g3.2|b1|TPR_default_or|perth|C0|calibration\endcsname{300}
\expandafter\def\csname cvd@g3.2|b1|TPR_default_or|perth|C0|calibration\endcsname{300}
\expandafter\def\csname cv@g3.2|b1|TPR_default_or|perth|C1b|appraisal\endcsname{0.997}
\expandafter\def\csname cvlo@g3.2|b1|TPR_default_or|perth|C1b|appraisal\endcsname{99.0}
\expandafter\def\csname cvhi@g3.2|b1|TPR_default_or|perth|C1b|appraisal\endcsname{100.0}
\expandafter\def\csname cvn@g3.2|b1|TPR_default_or|perth|C1b|appraisal\endcsname{299}
\expandafter\def\csname cvd@g3.2|b1|TPR_default_or|perth|C1b|appraisal\endcsname{300}
\expandafter\def\csname cv@g3.2|b1|TPR_default_or|perth|C1b|calibration\endcsname{1}
\expandafter\def\csname cvlo@g3.2|b1|TPR_default_or|perth|C1b|calibration\endcsname{100.0}
\expandafter\def\csname cvhi@g3.2|b1|TPR_default_or|perth|C1b|calibration\endcsname{100.0}
\expandafter\def\csname cvn@g3.2|b1|TPR_default_or|perth|C1b|calibration\endcsname{300}
\expandafter\def\csname cvd@g3.2|b1|TPR_default_or|perth|C1b|calibration\endcsname{300}
\expandafter\def\csname cv@g3.2|b1|TPR_default_or|perth|P1+A|appraisal\endcsname{0.9}
\expandafter\def\csname cvlo@g3.2|b1|TPR_default_or|perth|P1+A|appraisal\endcsname{85.2}
\expandafter\def\csname cvhi@g3.2|b1|TPR_default_or|perth|P1+A|appraisal\endcsname{94.3}
\expandafter\def\csname cvn@g3.2|b1|TPR_default_or|perth|P1+A|appraisal\endcsname{270}
\expandafter\def\csname cvd@g3.2|b1|TPR_default_or|perth|P1+A|appraisal\endcsname{300}
\expandafter\def\csname cv@g3.2|b1|TPR_default_or|perth|P1+A|calibration\endcsname{0.927}
\expandafter\def\csname cvlo@g3.2|b1|TPR_default_or|perth|P1+A|calibration\endcsname{88.7}
\expandafter\def\csname cvhi@g3.2|b1|TPR_default_or|perth|P1+A|calibration\endcsname{96.0}
\expandafter\def\csname cvn@g3.2|b1|TPR_default_or|perth|P1+A|calibration\endcsname{278}
\expandafter\def\csname cvd@g3.2|b1|TPR_default_or|perth|P1+A|calibration\endcsname{300}
\expandafter\def\csname cv@g3.2|b1|TPR_default_or|perth|P1|appraisal\endcsname{0.96}
\expandafter\def\csname cvlo@g3.2|b1|TPR_default_or|perth|P1|appraisal\endcsname{93.3}
\expandafter\def\csname cvhi@g3.2|b1|TPR_default_or|perth|P1|appraisal\endcsname{98.3}
\expandafter\def\csname cvn@g3.2|b1|TPR_default_or|perth|P1|appraisal\endcsname{288}
\expandafter\def\csname cvd@g3.2|b1|TPR_default_or|perth|P1|appraisal\endcsname{300}
\expandafter\def\csname cv@g3.2|b1|TPR_default_or|perth|P1|calibration\endcsname{0.977}
\expandafter\def\csname cvlo@g3.2|b1|TPR_default_or|perth|P1|calibration\endcsname{95.7}
\expandafter\def\csname cvhi@g3.2|b1|TPR_default_or|perth|P1|calibration\endcsname{99.3}
\expandafter\def\csname cvn@g3.2|b1|TPR_default_or|perth|P1|calibration\endcsname{293}
\expandafter\def\csname cvd@g3.2|b1|TPR_default_or|perth|P1|calibration\endcsname{300}
\expandafter\def\csname cv@g3.2|b1|TPR_default_or|perth|P2+A|appraisal\endcsname{0.833}
\expandafter\def\csname cvlo@g3.2|b1|TPR_default_or|perth|P2+A|appraisal\endcsname{77.4}
\expandafter\def\csname cvhi@g3.2|b1|TPR_default_or|perth|P2+A|appraisal\endcsname{88.8}
\expandafter\def\csname cvn@g3.2|b1|TPR_default_or|perth|P2+A|appraisal\endcsname{250}
\expandafter\def\csname cvd@g3.2|b1|TPR_default_or|perth|P2+A|appraisal\endcsname{300}
\expandafter\def\csname cv@g3.2|b1|TPR_default_or|perth|P2+A|calibration\endcsname{0.86}
\expandafter\def\csname cvlo@g3.2|b1|TPR_default_or|perth|P2+A|calibration\endcsname{81.2}
\expandafter\def\csname cvhi@g3.2|b1|TPR_default_or|perth|P2+A|calibration\endcsname{90.4}
\expandafter\def\csname cvn@g3.2|b1|TPR_default_or|perth|P2+A|calibration\endcsname{258}
\expandafter\def\csname cvd@g3.2|b1|TPR_default_or|perth|P2+A|calibration\endcsname{300}
\expandafter\def\csname cv@g3.2|b1|TPR_default_or|perth|P2|appraisal\endcsname{0.927}
\expandafter\def\csname cvlo@g3.2|b1|TPR_default_or|perth|P2|appraisal\endcsname{89.4}
\expandafter\def\csname cvhi@g3.2|b1|TPR_default_or|perth|P2|appraisal\endcsname{95.7}
\expandafter\def\csname cvn@g3.2|b1|TPR_default_or|perth|P2|appraisal\endcsname{278}
\expandafter\def\csname cvd@g3.2|b1|TPR_default_or|perth|P2|appraisal\endcsname{300}
\expandafter\def\csname cv@g3.2|b1|TPR_default_or|perth|P2|calibration\endcsname{0.937}
\expandafter\def\csname cvlo@g3.2|b1|TPR_default_or|perth|P2|calibration\endcsname{90.4}
\expandafter\def\csname cvhi@g3.2|b1|TPR_default_or|perth|P2|calibration\endcsname{96.6}
\expandafter\def\csname cvn@g3.2|b1|TPR_default_or|perth|P2|calibration\endcsname{281}
\expandafter\def\csname cvd@g3.2|b1|TPR_default_or|perth|P2|calibration\endcsname{300}
\expandafter\def\csname cv@g3.2|b1|TPR_default_or|perth|P3+A|appraisal\endcsname{0.6}
\expandafter\def\csname cvlo@g3.2|b1|TPR_default_or|perth|P3+A|appraisal\endcsname{52.0}
\expandafter\def\csname cvhi@g3.2|b1|TPR_default_or|perth|P3+A|appraisal\endcsname{68.2}
\expandafter\def\csname cvn@g3.2|b1|TPR_default_or|perth|P3+A|appraisal\endcsname{180}
\expandafter\def\csname cvd@g3.2|b1|TPR_default_or|perth|P3+A|appraisal\endcsname{300}
\expandafter\def\csname cv@g3.2|b1|TPR_default_or|perth|P3+A|calibration\endcsname{0.657}
\expandafter\def\csname cvlo@g3.2|b1|TPR_default_or|perth|P3+A|calibration\endcsname{58.5}
\expandafter\def\csname cvhi@g3.2|b1|TPR_default_or|perth|P3+A|calibration\endcsname{72.5}
\expandafter\def\csname cvn@g3.2|b1|TPR_default_or|perth|P3+A|calibration\endcsname{197}
\expandafter\def\csname cvd@g3.2|b1|TPR_default_or|perth|P3+A|calibration\endcsname{300}
\expandafter\def\csname cv@g3.2|b1|TPR_default_or|perth|P3|appraisal\endcsname{0.853}
\expandafter\def\csname cvlo@g3.2|b1|TPR_default_or|perth|P3|appraisal\endcsname{79.1}
\expandafter\def\csname cvhi@g3.2|b1|TPR_default_or|perth|P3|appraisal\endcsname{91.1}
\expandafter\def\csname cvn@g3.2|b1|TPR_default_or|perth|P3|appraisal\endcsname{256}
\expandafter\def\csname cvd@g3.2|b1|TPR_default_or|perth|P3|appraisal\endcsname{300}
\expandafter\def\csname cv@g3.2|b1|TPR_default_or|perth|P3|calibration\endcsname{0.893}
\expandafter\def\csname cvlo@g3.2|b1|TPR_default_or|perth|P3|calibration\endcsname{84.2}
\expandafter\def\csname cvhi@g3.2|b1|TPR_default_or|perth|P3|calibration\endcsname{93.4}
\expandafter\def\csname cvn@g3.2|b1|TPR_default_or|perth|P3|calibration\endcsname{268}
\expandafter\def\csname cvd@g3.2|b1|TPR_default_or|perth|P3|calibration\endcsname{300}
\expandafter\def\csname cv@g3.2|b1|TPR_default_or|perth|P4a+A|appraisal\endcsname{0.133}
\expandafter\def\csname cvlo@g3.2|b1|TPR_default_or|perth|P4a+A|appraisal\endcsname{7.4}
\expandafter\def\csname cvhi@g3.2|b1|TPR_default_or|perth|P4a+A|appraisal\endcsname{19.3}
\expandafter\def\csname cvn@g3.2|b1|TPR_default_or|perth|P4a+A|appraisal\endcsname{40}
\expandafter\def\csname cvd@g3.2|b1|TPR_default_or|perth|P4a+A|appraisal\endcsname{300}
\expandafter\def\csname cv@g3.2|b1|TPR_default_or|perth|P4a+A|calibration\endcsname{0.15}
\expandafter\def\csname cvlo@g3.2|b1|TPR_default_or|perth|P4a+A|calibration\endcsname{9.4}
\expandafter\def\csname cvhi@g3.2|b1|TPR_default_or|perth|P4a+A|calibration\endcsname{21.3}
\expandafter\def\csname cvn@g3.2|b1|TPR_default_or|perth|P4a+A|calibration\endcsname{45}
\expandafter\def\csname cvd@g3.2|b1|TPR_default_or|perth|P4a+A|calibration\endcsname{300}
\expandafter\def\csname cv@g3.2|b1|TPR_default_or|perth|P4a|appraisal\endcsname{0.407}
\expandafter\def\csname cvlo@g3.2|b1|TPR_default_or|perth|P4a|appraisal\endcsname{31.5}
\expandafter\def\csname cvhi@g3.2|b1|TPR_default_or|perth|P4a|appraisal\endcsname{49.7}
\expandafter\def\csname cvn@g3.2|b1|TPR_default_or|perth|P4a|appraisal\endcsname{122}
\expandafter\def\csname cvd@g3.2|b1|TPR_default_or|perth|P4a|appraisal\endcsname{300}
\expandafter\def\csname cv@g3.2|b1|TPR_default_or|perth|P4a|calibration\endcsname{0.407}
\expandafter\def\csname cvlo@g3.2|b1|TPR_default_or|perth|P4a|calibration\endcsname{32.5}
\expandafter\def\csname cvhi@g3.2|b1|TPR_default_or|perth|P4a|calibration\endcsname{48.8}
\expandafter\def\csname cvn@g3.2|b1|TPR_default_or|perth|P4a|calibration\endcsname{122}
\expandafter\def\csname cvd@g3.2|b1|TPR_default_or|perth|P4a|calibration\endcsname{300}
\expandafter\def\csname cv@g3.2|b1|TPRdiff_b1_minus_g1|audioseal_base|C0|appraisal\endcsname{0.0}
\expandafter\def\csname cvlo@g3.2|b1|TPRdiff_b1_minus_g1|audioseal_base|C0|appraisal\endcsname{0.0}
\expandafter\def\csname cvhi@g3.2|b1|TPRdiff_b1_minus_g1|audioseal_base|C0|appraisal\endcsname{0.0}
\expandafter\def\csname cvd@g3.2|b1|TPRdiff_b1_minus_g1|audioseal_base|C0|appraisal\endcsname{300}
\expandafter\def\csname cv@g3.2|b1|TPRdiff_b1_minus_g1|audioseal_base|C0|calibration\endcsname{0.0}
\expandafter\def\csname cvlo@g3.2|b1|TPRdiff_b1_minus_g1|audioseal_base|C0|calibration\endcsname{0.0}
\expandafter\def\csname cvhi@g3.2|b1|TPRdiff_b1_minus_g1|audioseal_base|C0|calibration\endcsname{0.0}
\expandafter\def\csname cvd@g3.2|b1|TPRdiff_b1_minus_g1|audioseal_base|C0|calibration\endcsname{300}
\expandafter\def\csname cv@g3.2|b1|TPRdiff_b1_minus_g1|audioseal_base|P1+A|appraisal\endcsname{56.7}
\expandafter\def\csname cvlo@g3.2|b1|TPRdiff_b1_minus_g1|audioseal_base|P1+A|appraisal\endcsname{49.0}
\expandafter\def\csname cvhi@g3.2|b1|TPRdiff_b1_minus_g1|audioseal_base|P1+A|appraisal\endcsname{64.2}
\expandafter\def\csname cvd@g3.2|b1|TPRdiff_b1_minus_g1|audioseal_base|P1+A|appraisal\endcsname{300}
\expandafter\def\csname cv@g3.2|b1|TPRdiff_b1_minus_g1|audioseal_base|P1+A|calibration\endcsname{56.7}
\expandafter\def\csname cvlo@g3.2|b1|TPRdiff_b1_minus_g1|audioseal_base|P1+A|calibration\endcsname{49.8}
\expandafter\def\csname cvhi@g3.2|b1|TPRdiff_b1_minus_g1|audioseal_base|P1+A|calibration\endcsname{63.2}
\expandafter\def\csname cvd@g3.2|b1|TPRdiff_b1_minus_g1|audioseal_base|P1+A|calibration\endcsname{300}
\expandafter\def\csname cv@g3.2|b1|TPRdiff_b1_minus_g1|audioseal_base|P1|appraisal\endcsname{65.7}
\expandafter\def\csname cvlo@g3.2|b1|TPRdiff_b1_minus_g1|audioseal_base|P1|appraisal\endcsname{58.5}
\expandafter\def\csname cvhi@g3.2|b1|TPRdiff_b1_minus_g1|audioseal_base|P1|appraisal\endcsname{72.9}
\expandafter\def\csname cvd@g3.2|b1|TPRdiff_b1_minus_g1|audioseal_base|P1|appraisal\endcsname{300}
\expandafter\def\csname cv@g3.2|b1|TPRdiff_b1_minus_g1|audioseal_base|P1|calibration\endcsname{68.7}
\expandafter\def\csname cvlo@g3.2|b1|TPRdiff_b1_minus_g1|audioseal_base|P1|calibration\endcsname{61.4}
\expandafter\def\csname cvhi@g3.2|b1|TPRdiff_b1_minus_g1|audioseal_base|P1|calibration\endcsname{75.1}
\expandafter\def\csname cvd@g3.2|b1|TPRdiff_b1_minus_g1|audioseal_base|P1|calibration\endcsname{300}
\expandafter\def\csname cv@g3.2|b1|TPRdiff_b1_minus_g1|audioseal_base|P2+A|appraisal\endcsname{43.3}
\expandafter\def\csname cvlo@g3.2|b1|TPRdiff_b1_minus_g1|audioseal_base|P2+A|appraisal\endcsname{36.0}
\expandafter\def\csname cvhi@g3.2|b1|TPRdiff_b1_minus_g1|audioseal_base|P2+A|appraisal\endcsname{51.0}
\expandafter\def\csname cvd@g3.2|b1|TPRdiff_b1_minus_g1|audioseal_base|P2+A|appraisal\endcsname{300}
\expandafter\def\csname cv@g3.2|b1|TPRdiff_b1_minus_g1|audioseal_base|P2+A|calibration\endcsname{43.0}
\expandafter\def\csname cvlo@g3.2|b1|TPRdiff_b1_minus_g1|audioseal_base|P2+A|calibration\endcsname{36.3}
\expandafter\def\csname cvhi@g3.2|b1|TPRdiff_b1_minus_g1|audioseal_base|P2+A|calibration\endcsname{50.0}
\expandafter\def\csname cvd@g3.2|b1|TPRdiff_b1_minus_g1|audioseal_base|P2+A|calibration\endcsname{300}
\expandafter\def\csname cv@g3.2|b1|TPRdiff_b1_minus_g1|audioseal_base|P2|appraisal\endcsname{-0.7}
\expandafter\def\csname cvlo@g3.2|b1|TPRdiff_b1_minus_g1|audioseal_base|P2|appraisal\endcsname{-2.3}
\expandafter\def\csname cvhi@g3.2|b1|TPRdiff_b1_minus_g1|audioseal_base|P2|appraisal\endcsname{1.0}
\expandafter\def\csname cvd@g3.2|b1|TPRdiff_b1_minus_g1|audioseal_base|P2|appraisal\endcsname{300}
\expandafter\def\csname cv@g3.2|b1|TPRdiff_b1_minus_g1|audioseal_base|P2|calibration\endcsname{-0.3}
\expandafter\def\csname cvlo@g3.2|b1|TPRdiff_b1_minus_g1|audioseal_base|P2|calibration\endcsname{-1.0}
\expandafter\def\csname cvhi@g3.2|b1|TPRdiff_b1_minus_g1|audioseal_base|P2|calibration\endcsname{0.0}
\expandafter\def\csname cvd@g3.2|b1|TPRdiff_b1_minus_g1|audioseal_base|P2|calibration\endcsname{300}
\expandafter\def\csname cv@g3.2|b1|TPRdiff_b1_minus_g1|audioseal_base|P3+A|appraisal\endcsname{56.0}
\expandafter\def\csname cvlo@g3.2|b1|TPRdiff_b1_minus_g1|audioseal_base|P3+A|appraisal\endcsname{49.2}
\expandafter\def\csname cvhi@g3.2|b1|TPRdiff_b1_minus_g1|audioseal_base|P3+A|appraisal\endcsname{62.5}
\expandafter\def\csname cvd@g3.2|b1|TPRdiff_b1_minus_g1|audioseal_base|P3+A|appraisal\endcsname{300}
\expandafter\def\csname cv@g3.2|b1|TPRdiff_b1_minus_g1|audioseal_base|P3+A|calibration\endcsname{63.7}
\expandafter\def\csname cvlo@g3.2|b1|TPRdiff_b1_minus_g1|audioseal_base|P3+A|calibration\endcsname{57.4}
\expandafter\def\csname cvhi@g3.2|b1|TPRdiff_b1_minus_g1|audioseal_base|P3+A|calibration\endcsname{70.0}
\expandafter\def\csname cvd@g3.2|b1|TPRdiff_b1_minus_g1|audioseal_base|P3+A|calibration\endcsname{300}
\expandafter\def\csname cv@g3.2|b1|TPRdiff_b1_minus_g1|audioseal_base|P3|appraisal\endcsname{54.7}
\expandafter\def\csname cvlo@g3.2|b1|TPRdiff_b1_minus_g1|audioseal_base|P3|appraisal\endcsname{48.2}
\expandafter\def\csname cvhi@g3.2|b1|TPRdiff_b1_minus_g1|audioseal_base|P3|appraisal\endcsname{61.0}
\expandafter\def\csname cvd@g3.2|b1|TPRdiff_b1_minus_g1|audioseal_base|P3|appraisal\endcsname{300}
\expandafter\def\csname cv@g3.2|b1|TPRdiff_b1_minus_g1|audioseal_base|P3|calibration\endcsname{57.0}
\expandafter\def\csname cvlo@g3.2|b1|TPRdiff_b1_minus_g1|audioseal_base|P3|calibration\endcsname{50.2}
\expandafter\def\csname cvhi@g3.2|b1|TPRdiff_b1_minus_g1|audioseal_base|P3|calibration\endcsname{63.5}
\expandafter\def\csname cvd@g3.2|b1|TPRdiff_b1_minus_g1|audioseal_base|P3|calibration\endcsname{300}
\expandafter\def\csname cv@g3.2|b1|TPRdiff_b1_minus_g1|audioseal_base|P4a+A|appraisal\endcsname{2.0}
\expandafter\def\csname cvlo@g3.2|b1|TPRdiff_b1_minus_g1|audioseal_base|P4a+A|appraisal\endcsname{0.3}
\expandafter\def\csname cvhi@g3.2|b1|TPRdiff_b1_minus_g1|audioseal_base|P4a+A|appraisal\endcsname{4.0}
\expandafter\def\csname cvd@g3.2|b1|TPRdiff_b1_minus_g1|audioseal_base|P4a+A|appraisal\endcsname{300}
\expandafter\def\csname cv@g3.2|b1|TPRdiff_b1_minus_g1|audioseal_base|P4a+A|calibration\endcsname{5.0}
\expandafter\def\csname cvlo@g3.2|b1|TPRdiff_b1_minus_g1|audioseal_base|P4a+A|calibration\endcsname{2.3}
\expandafter\def\csname cvhi@g3.2|b1|TPRdiff_b1_minus_g1|audioseal_base|P4a+A|calibration\endcsname{7.9}
\expandafter\def\csname cvd@g3.2|b1|TPRdiff_b1_minus_g1|audioseal_base|P4a+A|calibration\endcsname{300}
\expandafter\def\csname cv@g3.2|b1|TPRdiff_b1_minus_g1|audioseal_base|P4a|appraisal\endcsname{38.0}
\expandafter\def\csname cvlo@g3.2|b1|TPRdiff_b1_minus_g1|audioseal_base|P4a|appraisal\endcsname{31.9}
\expandafter\def\csname cvhi@g3.2|b1|TPRdiff_b1_minus_g1|audioseal_base|P4a|appraisal\endcsname{44.1}
\expandafter\def\csname cvd@g3.2|b1|TPRdiff_b1_minus_g1|audioseal_base|P4a|appraisal\endcsname{300}
\expandafter\def\csname cv@g3.2|b1|TPRdiff_b1_minus_g1|audioseal_base|P4a|calibration\endcsname{42.7}
\expandafter\def\csname cvlo@g3.2|b1|TPRdiff_b1_minus_g1|audioseal_base|P4a|calibration\endcsname{35.7}
\expandafter\def\csname cvhi@g3.2|b1|TPRdiff_b1_minus_g1|audioseal_base|P4a|calibration\endcsname{49.3}
\expandafter\def\csname cvd@g3.2|b1|TPRdiff_b1_minus_g1|audioseal_base|P4a|calibration\endcsname{300}
\expandafter\def\csname cv@g3.2|b1|TPRdiff_b1_minus_g1|aware_tol9|C0|appraisal\endcsname{0.0}
\expandafter\def\csname cvlo@g3.2|b1|TPRdiff_b1_minus_g1|aware_tol9|C0|appraisal\endcsname{0.0}
\expandafter\def\csname cvhi@g3.2|b1|TPRdiff_b1_minus_g1|aware_tol9|C0|appraisal\endcsname{0.0}
\expandafter\def\csname cvd@g3.2|b1|TPRdiff_b1_minus_g1|aware_tol9|C0|appraisal\endcsname{300}
\expandafter\def\csname cv@g3.2|b1|TPRdiff_b1_minus_g1|aware_tol9|C0|calibration\endcsname{0.0}
\expandafter\def\csname cvlo@g3.2|b1|TPRdiff_b1_minus_g1|aware_tol9|C0|calibration\endcsname{0.0}
\expandafter\def\csname cvhi@g3.2|b1|TPRdiff_b1_minus_g1|aware_tol9|C0|calibration\endcsname{0.0}
\expandafter\def\csname cvd@g3.2|b1|TPRdiff_b1_minus_g1|aware_tol9|C0|calibration\endcsname{300}
\expandafter\def\csname cv@g3.2|b1|TPRdiff_b1_minus_g1|aware_tol9|P1+A|appraisal\endcsname{-4.3}
\expandafter\def\csname cvlo@g3.2|b1|TPRdiff_b1_minus_g1|aware_tol9|P1+A|appraisal\endcsname{-7.1}
\expandafter\def\csname cvhi@g3.2|b1|TPRdiff_b1_minus_g1|aware_tol9|P1+A|appraisal\endcsname{-1.7}
\expandafter\def\csname cvd@g3.2|b1|TPRdiff_b1_minus_g1|aware_tol9|P1+A|appraisal\endcsname{300}
\expandafter\def\csname cv@g3.2|b1|TPRdiff_b1_minus_g1|aware_tol9|P1+A|calibration\endcsname{-5.3}
\expandafter\def\csname cvlo@g3.2|b1|TPRdiff_b1_minus_g1|aware_tol9|P1+A|calibration\endcsname{-8.5}
\expandafter\def\csname cvhi@g3.2|b1|TPRdiff_b1_minus_g1|aware_tol9|P1+A|calibration\endcsname{-2.7}
\expandafter\def\csname cvd@g3.2|b1|TPRdiff_b1_minus_g1|aware_tol9|P1+A|calibration\endcsname{300}
\expandafter\def\csname cv@g3.2|b1|TPRdiff_b1_minus_g1|aware_tol9|P1|appraisal\endcsname{-0.3}
\expandafter\def\csname cvlo@g3.2|b1|TPRdiff_b1_minus_g1|aware_tol9|P1|appraisal\endcsname{-3.0}
\expandafter\def\csname cvhi@g3.2|b1|TPRdiff_b1_minus_g1|aware_tol9|P1|appraisal\endcsname{2.6}
\expandafter\def\csname cvd@g3.2|b1|TPRdiff_b1_minus_g1|aware_tol9|P1|appraisal\endcsname{300}
\expandafter\def\csname cv@g3.2|b1|TPRdiff_b1_minus_g1|aware_tol9|P1|calibration\endcsname{-0.3}
\expandafter\def\csname cvlo@g3.2|b1|TPRdiff_b1_minus_g1|aware_tol9|P1|calibration\endcsname{-3.0}
\expandafter\def\csname cvhi@g3.2|b1|TPRdiff_b1_minus_g1|aware_tol9|P1|calibration\endcsname{2.3}
\expandafter\def\csname cvd@g3.2|b1|TPRdiff_b1_minus_g1|aware_tol9|P1|calibration\endcsname{300}
\expandafter\def\csname cv@g3.2|b1|TPRdiff_b1_minus_g1|aware_tol9|P2+A|appraisal\endcsname{0.0}
\expandafter\def\csname cvlo@g3.2|b1|TPRdiff_b1_minus_g1|aware_tol9|P2+A|appraisal\endcsname{-1.7}
\expandafter\def\csname cvhi@g3.2|b1|TPRdiff_b1_minus_g1|aware_tol9|P2+A|appraisal\endcsname{1.7}
\expandafter\def\csname cvd@g3.2|b1|TPRdiff_b1_minus_g1|aware_tol9|P2+A|appraisal\endcsname{300}
\expandafter\def\csname cv@g3.2|b1|TPRdiff_b1_minus_g1|aware_tol9|P2+A|calibration\endcsname{1.0}
\expandafter\def\csname cvlo@g3.2|b1|TPRdiff_b1_minus_g1|aware_tol9|P2+A|calibration\endcsname{-0.7}
\expandafter\def\csname cvhi@g3.2|b1|TPRdiff_b1_minus_g1|aware_tol9|P2+A|calibration\endcsname{3.0}
\expandafter\def\csname cvd@g3.2|b1|TPRdiff_b1_minus_g1|aware_tol9|P2+A|calibration\endcsname{300}
\expandafter\def\csname cv@g3.2|b1|TPRdiff_b1_minus_g1|aware_tol9|P2|appraisal\endcsname{-3.0}
\expandafter\def\csname cvlo@g3.2|b1|TPRdiff_b1_minus_g1|aware_tol9|P2|appraisal\endcsname{-5.3}
\expandafter\def\csname cvhi@g3.2|b1|TPRdiff_b1_minus_g1|aware_tol9|P2|appraisal\endcsname{-1.0}
\expandafter\def\csname cvd@g3.2|b1|TPRdiff_b1_minus_g1|aware_tol9|P2|appraisal\endcsname{300}
\expandafter\def\csname cv@g3.2|b1|TPRdiff_b1_minus_g1|aware_tol9|P2|calibration\endcsname{-4.0}
\expandafter\def\csname cvlo@g3.2|b1|TPRdiff_b1_minus_g1|aware_tol9|P2|calibration\endcsname{-6.6}
\expandafter\def\csname cvhi@g3.2|b1|TPRdiff_b1_minus_g1|aware_tol9|P2|calibration\endcsname{-2.0}
\expandafter\def\csname cvd@g3.2|b1|TPRdiff_b1_minus_g1|aware_tol9|P2|calibration\endcsname{300}
\expandafter\def\csname cv@g3.2|b1|TPRdiff_b1_minus_g1|aware_tol9|P3+A|appraisal\endcsname{-4.3}
\expandafter\def\csname cvlo@g3.2|b1|TPRdiff_b1_minus_g1|aware_tol9|P3+A|appraisal\endcsname{-7.0}
\expandafter\def\csname cvhi@g3.2|b1|TPRdiff_b1_minus_g1|aware_tol9|P3+A|appraisal\endcsname{-1.7}
\expandafter\def\csname cvd@g3.2|b1|TPRdiff_b1_minus_g1|aware_tol9|P3+A|appraisal\endcsname{300}
\expandafter\def\csname cv@g3.2|b1|TPRdiff_b1_minus_g1|aware_tol9|P3+A|calibration\endcsname{-5.7}
\expandafter\def\csname cvlo@g3.2|b1|TPRdiff_b1_minus_g1|aware_tol9|P3+A|calibration\endcsname{-9.1}
\expandafter\def\csname cvhi@g3.2|b1|TPRdiff_b1_minus_g1|aware_tol9|P3+A|calibration\endcsname{-2.7}
\expandafter\def\csname cvd@g3.2|b1|TPRdiff_b1_minus_g1|aware_tol9|P3+A|calibration\endcsname{300}
\expandafter\def\csname cv@g3.2|b1|TPRdiff_b1_minus_g1|aware_tol9|P3|appraisal\endcsname{-0.7}
\expandafter\def\csname cvlo@g3.2|b1|TPRdiff_b1_minus_g1|aware_tol9|P3|appraisal\endcsname{-2.7}
\expandafter\def\csname cvhi@g3.2|b1|TPRdiff_b1_minus_g1|aware_tol9|P3|appraisal\endcsname{1.3}
\expandafter\def\csname cvd@g3.2|b1|TPRdiff_b1_minus_g1|aware_tol9|P3|appraisal\endcsname{300}
\expandafter\def\csname cv@g3.2|b1|TPRdiff_b1_minus_g1|aware_tol9|P3|calibration\endcsname{0.3}
\expandafter\def\csname cvlo@g3.2|b1|TPRdiff_b1_minus_g1|aware_tol9|P3|calibration\endcsname{-1.3}
\expandafter\def\csname cvhi@g3.2|b1|TPRdiff_b1_minus_g1|aware_tol9|P3|calibration\endcsname{2.3}
\expandafter\def\csname cvd@g3.2|b1|TPRdiff_b1_minus_g1|aware_tol9|P3|calibration\endcsname{300}
\expandafter\def\csname cv@g3.2|b1|TPRdiff_b1_minus_g1|aware_tol9|P4a+A|appraisal\endcsname{-0.3}
\expandafter\def\csname cvlo@g3.2|b1|TPRdiff_b1_minus_g1|aware_tol9|P4a+A|appraisal\endcsname{-1.0}
\expandafter\def\csname cvhi@g3.2|b1|TPRdiff_b1_minus_g1|aware_tol9|P4a+A|appraisal\endcsname{0.0}
\expandafter\def\csname cvd@g3.2|b1|TPRdiff_b1_minus_g1|aware_tol9|P4a+A|appraisal\endcsname{300}
\expandafter\def\csname cv@g3.2|b1|TPRdiff_b1_minus_g1|aware_tol9|P4a+A|calibration\endcsname{-0.7}
\expandafter\def\csname cvlo@g3.2|b1|TPRdiff_b1_minus_g1|aware_tol9|P4a+A|calibration\endcsname{-1.7}
\expandafter\def\csname cvhi@g3.2|b1|TPRdiff_b1_minus_g1|aware_tol9|P4a+A|calibration\endcsname{0.0}
\expandafter\def\csname cvd@g3.2|b1|TPRdiff_b1_minus_g1|aware_tol9|P4a+A|calibration\endcsname{300}
\expandafter\def\csname cv@g3.2|b1|TPRdiff_b1_minus_g1|aware_tol9|P4a|appraisal\endcsname{0.3}
\expandafter\def\csname cvlo@g3.2|b1|TPRdiff_b1_minus_g1|aware_tol9|P4a|appraisal\endcsname{0.0}
\expandafter\def\csname cvhi@g3.2|b1|TPRdiff_b1_minus_g1|aware_tol9|P4a|appraisal\endcsname{1.0}
\expandafter\def\csname cvd@g3.2|b1|TPRdiff_b1_minus_g1|aware_tol9|P4a|appraisal\endcsname{300}
\expandafter\def\csname cv@g3.2|b1|TPRdiff_b1_minus_g1|aware_tol9|P4a|calibration\endcsname{0.7}
\expandafter\def\csname cvlo@g3.2|b1|TPRdiff_b1_minus_g1|aware_tol9|P4a|calibration\endcsname{0.0}
\expandafter\def\csname cvhi@g3.2|b1|TPRdiff_b1_minus_g1|aware_tol9|P4a|calibration\endcsname{1.7}
\expandafter\def\csname cvd@g3.2|b1|TPRdiff_b1_minus_g1|aware_tol9|P4a|calibration\endcsname{300}
\expandafter\def\csname cv@g3.2|b1|TPRdiff_b1_minus_g1|perth|C0|appraisal\endcsname{0.3}
\expandafter\def\csname cvlo@g3.2|b1|TPRdiff_b1_minus_g1|perth|C0|appraisal\endcsname{0.0}
\expandafter\def\csname cvhi@g3.2|b1|TPRdiff_b1_minus_g1|perth|C0|appraisal\endcsname{1.0}
\expandafter\def\csname cvd@g3.2|b1|TPRdiff_b1_minus_g1|perth|C0|appraisal\endcsname{300}
\expandafter\def\csname cv@g3.2|b1|TPRdiff_b1_minus_g1|perth|C0|calibration\endcsname{0.7}
\expandafter\def\csname cvlo@g3.2|b1|TPRdiff_b1_minus_g1|perth|C0|calibration\endcsname{0.0}
\expandafter\def\csname cvhi@g3.2|b1|TPRdiff_b1_minus_g1|perth|C0|calibration\endcsname{1.7}
\expandafter\def\csname cvd@g3.2|b1|TPRdiff_b1_minus_g1|perth|C0|calibration\endcsname{300}
\expandafter\def\csname cv@g3.2|b1|TPRdiff_b1_minus_g1|perth|P1+A|appraisal\endcsname{0.7}
\expandafter\def\csname cvlo@g3.2|b1|TPRdiff_b1_minus_g1|perth|P1+A|appraisal\endcsname{0.0}
\expandafter\def\csname cvhi@g3.2|b1|TPRdiff_b1_minus_g1|perth|P1+A|appraisal\endcsname{1.7}
\expandafter\def\csname cvd@g3.2|b1|TPRdiff_b1_minus_g1|perth|P1+A|appraisal\endcsname{300}
\expandafter\def\csname cv@g3.2|b1|TPRdiff_b1_minus_g1|perth|P1+A|calibration\endcsname{-0.3}
\expandafter\def\csname cvlo@g3.2|b1|TPRdiff_b1_minus_g1|perth|P1+A|calibration\endcsname{-1.7}
\expandafter\def\csname cvhi@g3.2|b1|TPRdiff_b1_minus_g1|perth|P1+A|calibration\endcsname{0.7}
\expandafter\def\csname cvd@g3.2|b1|TPRdiff_b1_minus_g1|perth|P1+A|calibration\endcsname{300}
\expandafter\def\csname cv@g3.2|b1|TPRdiff_b1_minus_g1|perth|P1|appraisal\endcsname{0.7}
\expandafter\def\csname cvlo@g3.2|b1|TPRdiff_b1_minus_g1|perth|P1|appraisal\endcsname{0.0}
\expandafter\def\csname cvhi@g3.2|b1|TPRdiff_b1_minus_g1|perth|P1|appraisal\endcsname{1.7}
\expandafter\def\csname cvd@g3.2|b1|TPRdiff_b1_minus_g1|perth|P1|appraisal\endcsname{300}
\expandafter\def\csname cv@g3.2|b1|TPRdiff_b1_minus_g1|perth|P1|calibration\endcsname{1.3}
\expandafter\def\csname cvlo@g3.2|b1|TPRdiff_b1_minus_g1|perth|P1|calibration\endcsname{0.3}
\expandafter\def\csname cvhi@g3.2|b1|TPRdiff_b1_minus_g1|perth|P1|calibration\endcsname{2.7}
\expandafter\def\csname cvd@g3.2|b1|TPRdiff_b1_minus_g1|perth|P1|calibration\endcsname{300}
\expandafter\def\csname cv@g3.2|b1|TPRdiff_b1_minus_g1|perth|P2+A|appraisal\endcsname{2.3}
\expandafter\def\csname cvlo@g3.2|b1|TPRdiff_b1_minus_g1|perth|P2+A|appraisal\endcsname{0.7}
\expandafter\def\csname cvhi@g3.2|b1|TPRdiff_b1_minus_g1|perth|P2+A|appraisal\endcsname{4.6}
\expandafter\def\csname cvd@g3.2|b1|TPRdiff_b1_minus_g1|perth|P2+A|appraisal\endcsname{300}
\expandafter\def\csname cv@g3.2|b1|TPRdiff_b1_minus_g1|perth|P2+A|calibration\endcsname{0.0}
\expandafter\def\csname cvlo@g3.2|b1|TPRdiff_b1_minus_g1|perth|P2+A|calibration\endcsname{-1.0}
\expandafter\def\csname cvhi@g3.2|b1|TPRdiff_b1_minus_g1|perth|P2+A|calibration\endcsname{1.0}
\expandafter\def\csname cvd@g3.2|b1|TPRdiff_b1_minus_g1|perth|P2+A|calibration\endcsname{300}
\expandafter\def\csname cv@g3.2|b1|TPRdiff_b1_minus_g1|perth|P2|appraisal\endcsname{-2.0}
\expandafter\def\csname cvlo@g3.2|b1|TPRdiff_b1_minus_g1|perth|P2|appraisal\endcsname{-4.0}
\expandafter\def\csname cvhi@g3.2|b1|TPRdiff_b1_minus_g1|perth|P2|appraisal\endcsname{-0.3}
\expandafter\def\csname cvd@g3.2|b1|TPRdiff_b1_minus_g1|perth|P2|appraisal\endcsname{300}
\expandafter\def\csname cv@g3.2|b1|TPRdiff_b1_minus_g1|perth|P2|calibration\endcsname{0.3}
\expandafter\def\csname cvlo@g3.2|b1|TPRdiff_b1_minus_g1|perth|P2|calibration\endcsname{0.0}
\expandafter\def\csname cvhi@g3.2|b1|TPRdiff_b1_minus_g1|perth|P2|calibration\endcsname{1.0}
\expandafter\def\csname cvd@g3.2|b1|TPRdiff_b1_minus_g1|perth|P2|calibration\endcsname{300}
\expandafter\def\csname cv@g3.2|b1|TPRdiff_b1_minus_g1|perth|P3+A|appraisal\endcsname{2.0}
\expandafter\def\csname cvlo@g3.2|b1|TPRdiff_b1_minus_g1|perth|P3+A|appraisal\endcsname{0.7}
\expandafter\def\csname cvhi@g3.2|b1|TPRdiff_b1_minus_g1|perth|P3+A|appraisal\endcsname{3.6}
\expandafter\def\csname cvd@g3.2|b1|TPRdiff_b1_minus_g1|perth|P3+A|appraisal\endcsname{300}
\expandafter\def\csname cv@g3.2|b1|TPRdiff_b1_minus_g1|perth|P3+A|calibration\endcsname{2.3}
\expandafter\def\csname cvlo@g3.2|b1|TPRdiff_b1_minus_g1|perth|P3+A|calibration\endcsname{1.0}
\expandafter\def\csname cvhi@g3.2|b1|TPRdiff_b1_minus_g1|perth|P3+A|calibration\endcsname{4.0}
\expandafter\def\csname cvd@g3.2|b1|TPRdiff_b1_minus_g1|perth|P3+A|calibration\endcsname{300}
\expandafter\def\csname cv@g3.2|b1|TPRdiff_b1_minus_g1|perth|P3|appraisal\endcsname{-0.7}
\expandafter\def\csname cvlo@g3.2|b1|TPRdiff_b1_minus_g1|perth|P3|appraisal\endcsname{-1.7}
\expandafter\def\csname cvhi@g3.2|b1|TPRdiff_b1_minus_g1|perth|P3|appraisal\endcsname{0.0}
\expandafter\def\csname cvd@g3.2|b1|TPRdiff_b1_minus_g1|perth|P3|appraisal\endcsname{300}
\expandafter\def\csname cv@g3.2|b1|TPRdiff_b1_minus_g1|perth|P3|calibration\endcsname{-1.7}
\expandafter\def\csname cvlo@g3.2|b1|TPRdiff_b1_minus_g1|perth|P3|calibration\endcsname{-3.3}
\expandafter\def\csname cvhi@g3.2|b1|TPRdiff_b1_minus_g1|perth|P3|calibration\endcsname{-0.3}
\expandafter\def\csname cvd@g3.2|b1|TPRdiff_b1_minus_g1|perth|P3|calibration\endcsname{300}
\expandafter\def\csname cv@g3.2|b1|TPRdiff_b1_minus_g1|perth|P4a+A|appraisal\endcsname{2.0}
\expandafter\def\csname cvlo@g3.2|b1|TPRdiff_b1_minus_g1|perth|P4a+A|appraisal\endcsname{0.7}
\expandafter\def\csname cvhi@g3.2|b1|TPRdiff_b1_minus_g1|perth|P4a+A|appraisal\endcsname{3.7}
\expandafter\def\csname cvd@g3.2|b1|TPRdiff_b1_minus_g1|perth|P4a+A|appraisal\endcsname{300}
\expandafter\def\csname cv@g3.2|b1|TPRdiff_b1_minus_g1|perth|P4a+A|calibration\endcsname{2.3}
\expandafter\def\csname cvlo@g3.2|b1|TPRdiff_b1_minus_g1|perth|P4a+A|calibration\endcsname{1.0}
\expandafter\def\csname cvhi@g3.2|b1|TPRdiff_b1_minus_g1|perth|P4a+A|calibration\endcsname{4.0}
\expandafter\def\csname cvd@g3.2|b1|TPRdiff_b1_minus_g1|perth|P4a+A|calibration\endcsname{300}
\expandafter\def\csname cv@g3.2|b1|TPRdiff_b1_minus_g1|perth|P4a|appraisal\endcsname{3.0}
\expandafter\def\csname cvlo@g3.2|b1|TPRdiff_b1_minus_g1|perth|P4a|appraisal\endcsname{1.0}
\expandafter\def\csname cvhi@g3.2|b1|TPRdiff_b1_minus_g1|perth|P4a|appraisal\endcsname{5.0}
\expandafter\def\csname cvd@g3.2|b1|TPRdiff_b1_minus_g1|perth|P4a|appraisal\endcsname{300}
\expandafter\def\csname cv@g3.2|b1|TPRdiff_b1_minus_g1|perth|P4a|calibration\endcsname{0.7}
\expandafter\def\csname cvlo@g3.2|b1|TPRdiff_b1_minus_g1|perth|P4a|calibration\endcsname{-1.3}
\expandafter\def\csname cvhi@g3.2|b1|TPRdiff_b1_minus_g1|perth|P4a|calibration\endcsname{2.6}
\expandafter\def\csname cvd@g3.2|b1|TPRdiff_b1_minus_g1|perth|P4a|calibration\endcsname{300}
\expandafter\def\csname cv@g3.2|b1|shift_equiv|audioseal_base|cells_p_equal\endcsname{0.0707}
\expandafter\def\csname cvn@g3.2|b1|shift_equiv|audioseal_base|cells_p_equal\endcsname{58}
\expandafter\def\csname cvd@g3.2|b1|shift_equiv|audioseal_base|cells_p_equal\endcsname{820}
\expandafter\def\csname cv@g3.2|b1|tau_search|audioseal_base|C0\endcsname{0.282}
\expandafter\def\csname cvd@g3.2|b1|tau_search|audioseal_base|C0\endcsname{5{,}567}
\expandafter\def\csname cv@g3.2|b1|tau_search|audioseal_base|C1b\endcsname{0.29}
\expandafter\def\csname cvd@g3.2|b1|tau_search|audioseal_base|C1b\endcsname{5{,}567}
\expandafter\def\csname cv@g3.2|b1|tau_search|audioseal_base|P1\endcsname{0.254}
\expandafter\def\csname cvd@g3.2|b1|tau_search|audioseal_base|P1\endcsname{5{,}567}
\expandafter\def\csname cv@g3.2|b1|tau_search|audioseal_base|P1+A\endcsname{0.288}
\expandafter\def\csname cvd@g3.2|b1|tau_search|audioseal_base|P1+A\endcsname{5{,}567}
\expandafter\def\csname cv@g3.2|b1|tau_search|audioseal_base|P2\endcsname{0.237}
\expandafter\def\csname cvd@g3.2|b1|tau_search|audioseal_base|P2\endcsname{5{,}567}
\expandafter\def\csname cv@g3.2|b1|tau_search|audioseal_base|P2+A\endcsname{0.297}
\expandafter\def\csname cvd@g3.2|b1|tau_search|audioseal_base|P2+A\endcsname{5{,}567}
\expandafter\def\csname cv@g3.2|b1|tau_search|audioseal_base|P3\endcsname{0.227}
\expandafter\def\csname cvd@g3.2|b1|tau_search|audioseal_base|P3\endcsname{5{,}567}
\expandafter\def\csname cv@g3.2|b1|tau_search|audioseal_base|P3+A\endcsname{0.261}
\expandafter\def\csname cvd@g3.2|b1|tau_search|audioseal_base|P3+A\endcsname{5{,}567}
\expandafter\def\csname cv@g3.2|b1|tau_search|audioseal_base|P4a\endcsname{0.269}
\expandafter\def\csname cvd@g3.2|b1|tau_search|audioseal_base|P4a\endcsname{5{,}567}
\expandafter\def\csname cv@g3.2|b1|tau_search|audioseal_base|P4a+A\endcsname{0.285}
\expandafter\def\csname cvd@g3.2|b1|tau_search|audioseal_base|P4a+A\endcsname{5{,}567}
\expandafter\def\csname cv@g3.2|b1|tau_search|aware_tol9|C0\endcsname{0.579}
\expandafter\def\csname cvd@g3.2|b1|tau_search|aware_tol9|C0\endcsname{5{,}567}
\expandafter\def\csname cv@g3.2|b1|tau_search|aware_tol9|P1\endcsname{0.556}
\expandafter\def\csname cvd@g3.2|b1|tau_search|aware_tol9|P1\endcsname{5{,}567}
\expandafter\def\csname cv@g3.2|b1|tau_search|aware_tol9|P1+A\endcsname{0.6}
\expandafter\def\csname cvd@g3.2|b1|tau_search|aware_tol9|P1+A\endcsname{5{,}567}
\expandafter\def\csname cv@g3.2|b1|tau_search|aware_tol9|P2\endcsname{0.565}
\expandafter\def\csname cvd@g3.2|b1|tau_search|aware_tol9|P2\endcsname{5{,}567}
\expandafter\def\csname cv@g3.2|b1|tau_search|aware_tol9|P2+A\endcsname{0.591}
\expandafter\def\csname cvd@g3.2|b1|tau_search|aware_tol9|P2+A\endcsname{5{,}567}
\expandafter\def\csname cv@g3.2|b1|tau_search|aware_tol9|P3\endcsname{0.585}
\expandafter\def\csname cvd@g3.2|b1|tau_search|aware_tol9|P3\endcsname{5{,}567}
\expandafter\def\csname cv@g3.2|b1|tau_search|aware_tol9|P3+A\endcsname{0.615}
\expandafter\def\csname cvd@g3.2|b1|tau_search|aware_tol9|P3+A\endcsname{5{,}567}
\expandafter\def\csname cv@g3.2|b1|tau_search|aware_tol9|P4a\endcsname{0.588}
\expandafter\def\csname cvd@g3.2|b1|tau_search|aware_tol9|P4a\endcsname{5{,}567}
\expandafter\def\csname cv@g3.2|b1|tau_search|aware_tol9|P4a+A\endcsname{0.596}
\expandafter\def\csname cvd@g3.2|b1|tau_search|aware_tol9|P4a+A\endcsname{5{,}567}
\expandafter\def\csname cv@g3.2|b1|tau_search|perth|C0\endcsname{0.905}
\expandafter\def\csname cvd@g3.2|b1|tau_search|perth|C0\endcsname{5{,}567}
\expandafter\def\csname cv@g3.2|b1|tau_search|perth|C1b\endcsname{0.87}
\expandafter\def\csname cvd@g3.2|b1|tau_search|perth|C1b\endcsname{5{,}567}
\expandafter\def\csname cv@g3.2|b1|tau_search|perth|P1\endcsname{0.743}
\expandafter\def\csname cvd@g3.2|b1|tau_search|perth|P1\endcsname{5{,}567}
\expandafter\def\csname cv@g3.2|b1|tau_search|perth|P1+A\endcsname{0.581}
\expandafter\def\csname cvd@g3.2|b1|tau_search|perth|P1+A\endcsname{5{,}567}
\expandafter\def\csname cv@g3.2|b1|tau_search|perth|P2\endcsname{0.566}
\expandafter\def\csname cvd@g3.2|b1|tau_search|perth|P2\endcsname{5{,}567}
\expandafter\def\csname cv@g3.2|b1|tau_search|perth|P2+A\endcsname{0.536}
\expandafter\def\csname cvd@g3.2|b1|tau_search|perth|P2+A\endcsname{5{,}567}
\expandafter\def\csname cv@g3.2|b1|tau_search|perth|P3\endcsname{0.638}
\expandafter\def\csname cvd@g3.2|b1|tau_search|perth|P3\endcsname{5{,}567}
\expandafter\def\csname cv@g3.2|b1|tau_search|perth|P3+A\endcsname{0.52}
\expandafter\def\csname cvd@g3.2|b1|tau_search|perth|P3+A\endcsname{5{,}567}
\expandafter\def\csname cv@g3.2|b1|tau_search|perth|P4a\endcsname{0.472}
\expandafter\def\csname cvd@g3.2|b1|tau_search|perth|P4a\endcsname{5{,}567}
\expandafter\def\csname cv@g3.2|b1|tau_search|perth|P4a+A\endcsname{0.408}
\expandafter\def\csname cvd@g3.2|b1|tau_search|perth|P4a+A\endcsname{5{,}567}
\expandafter\def\csname cv@g3.3|b2|n_train_utts\endcsname{2{,}000}
\expandafter\def\csname cvn@g3.3|b2|n_train_utts\endcsname{2{,}000}
\expandafter\def\csname cv@g3.3|b2|seed1|FPR_ub95|P1+A\endcsname{0.00165}
\expandafter\def\csname cvn@g3.3|b2|seed1|FPR_ub95|P1+A\endcsname{4}
\expandafter\def\csname cvd@g3.3|b2|seed1|FPR_ub95|P1+A\endcsname{5{,}559}
\expandafter\def\csname cv@g3.3|b2|seed1|FPR_ub95|P2+A\endcsname{0.00213}
\expandafter\def\csname cvn@g3.3|b2|seed1|FPR_ub95|P2+A\endcsname{6}
\expandafter\def\csname cvd@g3.3|b2|seed1|FPR_ub95|P2+A\endcsname{5{,}559}
\expandafter\def\csname cv@g3.3|b2|seed1|FPR_ub95|P3+A\endcsname{0.000539}
\expandafter\def\csname cvn@g3.3|b2|seed1|FPR_ub95|P3+A\endcsname{0}
\expandafter\def\csname cvd@g3.3|b2|seed1|FPR_ub95|P3+A\endcsname{5{,}559}
\expandafter\def\csname cv@g3.3|b2|seed1|FPR_ub95|P4a+A\endcsname{0.00139}
\expandafter\def\csname cvn@g3.3|b2|seed1|FPR_ub95|P4a+A\endcsname{3}
\expandafter\def\csname cvd@g3.3|b2|seed1|FPR_ub95|P4a+A\endcsname{5{,}559}
\expandafter\def\csname cv@g3.3|b2|seed1|TPR_calibrated|P1+A|appraisal\endcsname{0.813}
\expandafter\def\csname cvlo@g3.3|b2|seed1|TPR_calibrated|P1+A|appraisal\endcsname{74.7}
\expandafter\def\csname cvhi@g3.3|b2|seed1|TPR_calibrated|P1+A|appraisal\endcsname{87.3}
\expandafter\def\csname cvn@g3.3|b2|seed1|TPR_calibrated|P1+A|appraisal\endcsname{244}
\expandafter\def\csname cvd@g3.3|b2|seed1|TPR_calibrated|P1+A|appraisal\endcsname{300}
\expandafter\def\csname cv@g3.3|b2|seed1|TPR_calibrated|P2+A|appraisal\endcsname{0.727}
\expandafter\def\csname cvlo@g3.3|b2|seed1|TPR_calibrated|P2+A|appraisal\endcsname{65.6}
\expandafter\def\csname cvhi@g3.3|b2|seed1|TPR_calibrated|P2+A|appraisal\endcsname{79.8}
\expandafter\def\csname cvn@g3.3|b2|seed1|TPR_calibrated|P2+A|appraisal\endcsname{218}
\expandafter\def\csname cvd@g3.3|b2|seed1|TPR_calibrated|P2+A|appraisal\endcsname{300}
\expandafter\def\csname cv@g3.3|b2|seed1|TPR_calibrated|P3+A|appraisal\endcsname{0.797}
\expandafter\def\csname cvlo@g3.3|b2|seed1|TPR_calibrated|P3+A|appraisal\endcsname{73.1}
\expandafter\def\csname cvhi@g3.3|b2|seed1|TPR_calibrated|P3+A|appraisal\endcsname{85.8}
\expandafter\def\csname cvn@g3.3|b2|seed1|TPR_calibrated|P3+A|appraisal\endcsname{239}
\expandafter\def\csname cvd@g3.3|b2|seed1|TPR_calibrated|P3+A|appraisal\endcsname{300}
\expandafter\def\csname cv@g3.3|b2|seed1|TPR_calibrated|P4a+A|appraisal\endcsname{0.09}
\expandafter\def\csname cvlo@g3.3|b2|seed1|TPR_calibrated|P4a+A|appraisal\endcsname{5.9}
\expandafter\def\csname cvhi@g3.3|b2|seed1|TPR_calibrated|P4a+A|appraisal\endcsname{12.6}
\expandafter\def\csname cvn@g3.3|b2|seed1|TPR_calibrated|P4a+A|appraisal\endcsname{27}
\expandafter\def\csname cvd@g3.3|b2|seed1|TPR_calibrated|P4a+A|appraisal\endcsname{300}
\expandafter\def\csname cv@g3.3|b2|seed2|FPR_ub95|P1+A\endcsname{0.00139}
\expandafter\def\csname cvn@g3.3|b2|seed2|FPR_ub95|P1+A\endcsname{3}
\expandafter\def\csname cvd@g3.3|b2|seed2|FPR_ub95|P1+A\endcsname{5{,}559}
\expandafter\def\csname cv@g3.3|b2|seed2|FPR_ub95|P2+A\endcsname{0.00139}
\expandafter\def\csname cvn@g3.3|b2|seed2|FPR_ub95|P2+A\endcsname{3}
\expandafter\def\csname cvd@g3.3|b2|seed2|FPR_ub95|P2+A\endcsname{5{,}559}
\expandafter\def\csname cv@g3.3|b2|seed2|FPR_ub95|P3+A\endcsname{0.000539}
\expandafter\def\csname cvn@g3.3|b2|seed2|FPR_ub95|P3+A\endcsname{0}
\expandafter\def\csname cvd@g3.3|b2|seed2|FPR_ub95|P3+A\endcsname{5{,}559}
\expandafter\def\csname cv@g3.3|b2|seed2|FPR_ub95|P4a+A\endcsname{0.000853}
\expandafter\def\csname cvn@g3.3|b2|seed2|FPR_ub95|P4a+A\endcsname{1}
\expandafter\def\csname cvd@g3.3|b2|seed2|FPR_ub95|P4a+A\endcsname{5{,}559}
\expandafter\def\csname cv@g3.3|b2|seed2|TPR_calibrated|P1+A|appraisal\endcsname{0.8}
\expandafter\def\csname cvlo@g3.3|b2|seed2|TPR_calibrated|P1+A|appraisal\endcsname{73.8}
\expandafter\def\csname cvhi@g3.3|b2|seed2|TPR_calibrated|P1+A|appraisal\endcsname{85.9}
\expandafter\def\csname cvn@g3.3|b2|seed2|TPR_calibrated|P1+A|appraisal\endcsname{240}
\expandafter\def\csname cvd@g3.3|b2|seed2|TPR_calibrated|P1+A|appraisal\endcsname{300}
\expandafter\def\csname cv@g3.3|b2|seed2|TPR_calibrated|P2+A|appraisal\endcsname{0.71}
\expandafter\def\csname cvlo@g3.3|b2|seed2|TPR_calibrated|P2+A|appraisal\endcsname{63.4}
\expandafter\def\csname cvhi@g3.3|b2|seed2|TPR_calibrated|P2+A|appraisal\endcsname{78.4}
\expandafter\def\csname cvn@g3.3|b2|seed2|TPR_calibrated|P2+A|appraisal\endcsname{213}
\expandafter\def\csname cvd@g3.3|b2|seed2|TPR_calibrated|P2+A|appraisal\endcsname{300}
\expandafter\def\csname cv@g3.3|b2|seed2|TPR_calibrated|P3+A|appraisal\endcsname{0.787}
\expandafter\def\csname cvlo@g3.3|b2|seed2|TPR_calibrated|P3+A|appraisal\endcsname{72.7}
\expandafter\def\csname cvhi@g3.3|b2|seed2|TPR_calibrated|P3+A|appraisal\endcsname{84.3}
\expandafter\def\csname cvn@g3.3|b2|seed2|TPR_calibrated|P3+A|appraisal\endcsname{236}
\expandafter\def\csname cvd@g3.3|b2|seed2|TPR_calibrated|P3+A|appraisal\endcsname{300}
\expandafter\def\csname cv@g3.3|b2|seed2|TPR_calibrated|P4a+A|appraisal\endcsname{0.0667}
\expandafter\def\csname cvlo@g3.3|b2|seed2|TPR_calibrated|P4a+A|appraisal\endcsname{3.6}
\expandafter\def\csname cvhi@g3.3|b2|seed2|TPR_calibrated|P4a+A|appraisal\endcsname{10.2}
\expandafter\def\csname cvn@g3.3|b2|seed2|TPR_calibrated|P4a+A|appraisal\endcsname{20}
\expandafter\def\csname cvd@g3.3|b2|seed2|TPR_calibrated|P4a+A|appraisal\endcsname{300}
\expandafter\def\csname cv@g3.3|b2|selected_epochs\endcsname{13}
\expandafter\def\csname cvd@g3.3|b2|selected_epochs\endcsname{800}
\expandafter\def\csname cv@g3.3|b2|speaker_overlap_train_vs_cal_app\endcsname{0}
\expandafter\def\csname cvn@g3.3|b2|speaker_overlap_train_vs_cal_app\endcsname{0}
\expandafter\def\csname cvd@g3.3|b2|speaker_overlap_train_vs_cal_app\endcsname{244}
\expandafter\def\csname cv@g3.3|b2|train_wall_s|seed1\endcsname{1{,}407}
\expandafter\def\csname cvd@g3.3|b2|train_wall_s|seed1\endcsname{8{,}000}
\expandafter\def\csname cv@g3.3|b2|train_wall_s|seed2\endcsname{1{,}423}
\expandafter\def\csname cvd@g3.3|b2|train_wall_s|seed2\endcsname{8{,}000}
\expandafter\def\csname cv@g3.G4|B2|seed1|FPR_ub95|P1\endcsname{0.0026}
\expandafter\def\csname cvn@g3.G4|B2|seed1|FPR_ub95|P1\endcsname{8}
\expandafter\def\csname cvd@g3.G4|B2|seed1|FPR_ub95|P1\endcsname{5{,}559}
\expandafter\def\csname cv@g3.G4|B2|seed1|FPR_ub95|P2\endcsname{0.00213}
\expandafter\def\csname cvn@g3.G4|B2|seed1|FPR_ub95|P2\endcsname{6}
\expandafter\def\csname cvd@g3.G4|B2|seed1|FPR_ub95|P2\endcsname{5{,}559}
\expandafter\def\csname cv@g3.G4|B2|seed1|FPR_ub95|P3\endcsname{0.00165}
\expandafter\def\csname cvn@g3.G4|B2|seed1|FPR_ub95|P3\endcsname{4}
\expandafter\def\csname cvd@g3.G4|B2|seed1|FPR_ub95|P3\endcsname{5{,}559}
\expandafter\def\csname cv@g3.G4|B2|seed1|FPR_ub95|P4a\endcsname{0.00113}
\expandafter\def\csname cvn@g3.G4|B2|seed1|FPR_ub95|P4a\endcsname{2}
\expandafter\def\csname cvd@g3.G4|B2|seed1|FPR_ub95|P4a\endcsname{5{,}559}
\expandafter\def\csname cv@g3.G4|B2|seed1|TPR_calibrated|P1|appraisal\endcsname{1}
\expandafter\def\csname cvlo@g3.G4|B2|seed1|TPR_calibrated|P1|appraisal\endcsname{100.0}
\expandafter\def\csname cvhi@g3.G4|B2|seed1|TPR_calibrated|P1|appraisal\endcsname{100.0}
\expandafter\def\csname cvn@g3.G4|B2|seed1|TPR_calibrated|P1|appraisal\endcsname{300}
\expandafter\def\csname cvd@g3.G4|B2|seed1|TPR_calibrated|P1|appraisal\endcsname{300}
\expandafter\def\csname cv@g3.G4|B2|seed1|TPR_calibrated|P2|appraisal\endcsname{0.997}
\expandafter\def\csname cvlo@g3.G4|B2|seed1|TPR_calibrated|P2|appraisal\endcsname{99.0}
\expandafter\def\csname cvhi@g3.G4|B2|seed1|TPR_calibrated|P2|appraisal\endcsname{100.0}
\expandafter\def\csname cvn@g3.G4|B2|seed1|TPR_calibrated|P2|appraisal\endcsname{299}
\expandafter\def\csname cvd@g3.G4|B2|seed1|TPR_calibrated|P2|appraisal\endcsname{300}
\expandafter\def\csname cv@g3.G4|B2|seed1|TPR_calibrated|P3|appraisal\endcsname{0.993}
\expandafter\def\csname cvlo@g3.G4|B2|seed1|TPR_calibrated|P3|appraisal\endcsname{98.0}
\expandafter\def\csname cvhi@g3.G4|B2|seed1|TPR_calibrated|P3|appraisal\endcsname{100.0}
\expandafter\def\csname cvn@g3.G4|B2|seed1|TPR_calibrated|P3|appraisal\endcsname{298}
\expandafter\def\csname cvd@g3.G4|B2|seed1|TPR_calibrated|P3|appraisal\endcsname{300}
\expandafter\def\csname cv@g3.G4|B2|seed1|TPR_calibrated|P4a|appraisal\endcsname{0.773}
\expandafter\def\csname cvlo@g3.G4|B2|seed1|TPR_calibrated|P4a|appraisal\endcsname{71.3}
\expandafter\def\csname cvhi@g3.G4|B2|seed1|TPR_calibrated|P4a|appraisal\endcsname{83.0}
\expandafter\def\csname cvn@g3.G4|B2|seed1|TPR_calibrated|P4a|appraisal\endcsname{232}
\expandafter\def\csname cvd@g3.G4|B2|seed1|TPR_calibrated|P4a|appraisal\endcsname{300}
\expandafter\def\csname cv@g3.G4|B2|seed1|TPRdiff_vs_strongest|P2\endcsname{2.3}
\expandafter\def\csname cvlo@g3.G4|B2|seed1|TPRdiff_vs_strongest|P2\endcsname{0.7}
\expandafter\def\csname cvhi@g3.G4|B2|seed1|TPRdiff_vs_strongest|P2\endcsname{4.3}
\expandafter\def\csname cvd@g3.G4|B2|seed1|TPRdiff_vs_strongest|P2\endcsname{300}
\expandafter\def\csname cv@g3.G4|B2|seed1|TPRdiff_vs_strongest|P2|ci95_high\endcsname{4.3}
\expandafter\def\csname cvd@g3.G4|B2|seed1|TPRdiff_vs_strongest|P2|ci95_high\endcsname{300}
\expandafter\def\csname cv@g3.G4|B2|seed1|TPRdiff_vs_strongest|P2|ci95_low\endcsname{0.7}
\expandafter\def\csname cvd@g3.G4|B2|seed1|TPRdiff_vs_strongest|P2|ci95_low\endcsname{300}
\expandafter\def\csname cv@g3.G4|B2|seed1|TPRdiff_vs_strongest|P4a\endcsname{34.7}
\expandafter\def\csname cvlo@g3.G4|B2|seed1|TPRdiff_vs_strongest|P4a\endcsname{28.4}
\expandafter\def\csname cvhi@g3.G4|B2|seed1|TPRdiff_vs_strongest|P4a\endcsname{41.6}
\expandafter\def\csname cvd@g3.G4|B2|seed1|TPRdiff_vs_strongest|P4a\endcsname{300}
\expandafter\def\csname cv@g3.G4|B2|seed1|TPRdiff_vs_strongest|P4a|ci95_high\endcsname{41.6}
\expandafter\def\csname cvd@g3.G4|B2|seed1|TPRdiff_vs_strongest|P4a|ci95_high\endcsname{300}
\expandafter\def\csname cv@g3.G4|B2|seed1|TPRdiff_vs_strongest|P4a|ci95_low\endcsname{28.4}
\expandafter\def\csname cvd@g3.G4|B2|seed1|TPRdiff_vs_strongest|P4a|ci95_low\endcsname{300}
\expandafter\def\csname cv@g3.G4|B2|seed2|FPR_ub95|P1\endcsname{0.00305}
\expandafter\def\csname cvn@g3.G4|B2|seed2|FPR_ub95|P1\endcsname{10}
\expandafter\def\csname cvd@g3.G4|B2|seed2|FPR_ub95|P1\endcsname{5{,}559}
\expandafter\def\csname cv@g3.G4|B2|seed2|FPR_ub95|P2\endcsname{0.00165}
\expandafter\def\csname cvn@g3.G4|B2|seed2|FPR_ub95|P2\endcsname{4}
\expandafter\def\csname cvd@g3.G4|B2|seed2|FPR_ub95|P2\endcsname{5{,}559}
\expandafter\def\csname cv@g3.G4|B2|seed2|FPR_ub95|P3\endcsname{0.00139}
\expandafter\def\csname cvn@g3.G4|B2|seed2|FPR_ub95|P3\endcsname{3}
\expandafter\def\csname cvd@g3.G4|B2|seed2|FPR_ub95|P3\endcsname{5{,}559}
\expandafter\def\csname cv@g3.G4|B2|seed2|FPR_ub95|P4a\endcsname{0.000853}
\expandafter\def\csname cvn@g3.G4|B2|seed2|FPR_ub95|P4a\endcsname{1}
\expandafter\def\csname cvd@g3.G4|B2|seed2|FPR_ub95|P4a\endcsname{5{,}559}
\expandafter\def\csname cv@g3.G4|B2|seed2|TPR_calibrated|P1|appraisal\endcsname{1}
\expandafter\def\csname cvlo@g3.G4|B2|seed2|TPR_calibrated|P1|appraisal\endcsname{100.0}
\expandafter\def\csname cvhi@g3.G4|B2|seed2|TPR_calibrated|P1|appraisal\endcsname{100.0}
\expandafter\def\csname cvn@g3.G4|B2|seed2|TPR_calibrated|P1|appraisal\endcsname{300}
\expandafter\def\csname cvd@g3.G4|B2|seed2|TPR_calibrated|P1|appraisal\endcsname{300}
\expandafter\def\csname cv@g3.G4|B2|seed2|TPR_calibrated|P2|appraisal\endcsname{0.983}
\expandafter\def\csname cvlo@g3.G4|B2|seed2|TPR_calibrated|P2|appraisal\endcsname{96.3}
\expandafter\def\csname cvhi@g3.G4|B2|seed2|TPR_calibrated|P2|appraisal\endcsname{99.7}
\expandafter\def\csname cvn@g3.G4|B2|seed2|TPR_calibrated|P2|appraisal\endcsname{295}
\expandafter\def\csname cvd@g3.G4|B2|seed2|TPR_calibrated|P2|appraisal\endcsname{300}
\expandafter\def\csname cv@g3.G4|B2|seed2|TPR_calibrated|P3|appraisal\endcsname{0.993}
\expandafter\def\csname cvlo@g3.G4|B2|seed2|TPR_calibrated|P3|appraisal\endcsname{98.3}
\expandafter\def\csname cvhi@g3.G4|B2|seed2|TPR_calibrated|P3|appraisal\endcsname{100.0}
\expandafter\def\csname cvn@g3.G4|B2|seed2|TPR_calibrated|P3|appraisal\endcsname{298}
\expandafter\def\csname cvd@g3.G4|B2|seed2|TPR_calibrated|P3|appraisal\endcsname{300}
\expandafter\def\csname cv@g3.G4|B2|seed2|TPR_calibrated|P4a|appraisal\endcsname{0.697}
\expandafter\def\csname cvlo@g3.G4|B2|seed2|TPR_calibrated|P4a|appraisal\endcsname{62.6}
\expandafter\def\csname cvhi@g3.G4|B2|seed2|TPR_calibrated|P4a|appraisal\endcsname{76.1}
\expandafter\def\csname cvn@g3.G4|B2|seed2|TPR_calibrated|P4a|appraisal\endcsname{209}
\expandafter\def\csname cvd@g3.G4|B2|seed2|TPR_calibrated|P4a|appraisal\endcsname{300}
\expandafter\def\csname cv@g3.G4|B2|seed2|TPRdiff_vs_strongest|P2\endcsname{1.0}
\expandafter\def\csname cvlo@g3.G4|B2|seed2|TPRdiff_vs_strongest|P2\endcsname{-0.3}
\expandafter\def\csname cvhi@g3.G4|B2|seed2|TPRdiff_vs_strongest|P2\endcsname{2.7}
\expandafter\def\csname cvd@g3.G4|B2|seed2|TPRdiff_vs_strongest|P2\endcsname{300}
\expandafter\def\csname cv@g3.G4|B2|seed2|TPRdiff_vs_strongest|P2|ci95_high\endcsname{2.7}
\expandafter\def\csname cvd@g3.G4|B2|seed2|TPRdiff_vs_strongest|P2|ci95_high\endcsname{300}
\expandafter\def\csname cv@g3.G4|B2|seed2|TPRdiff_vs_strongest|P2|ci95_low\endcsname{-0.3}
\expandafter\def\csname cvd@g3.G4|B2|seed2|TPRdiff_vs_strongest|P2|ci95_low\endcsname{300}
\expandafter\def\csname cv@g3.G4|B2|seed2|TPRdiff_vs_strongest|P4a\endcsname{27.0}
\expandafter\def\csname cvlo@g3.G4|B2|seed2|TPRdiff_vs_strongest|P4a\endcsname{20.3}
\expandafter\def\csname cvhi@g3.G4|B2|seed2|TPRdiff_vs_strongest|P4a\endcsname{33.9}
\expandafter\def\csname cvd@g3.G4|B2|seed2|TPRdiff_vs_strongest|P4a\endcsname{300}
\expandafter\def\csname cv@g3.G4|B2|seed2|TPRdiff_vs_strongest|P4a|ci95_high\endcsname{33.9}
\expandafter\def\csname cvd@g3.G4|B2|seed2|TPRdiff_vs_strongest|P4a|ci95_high\endcsname{300}
\expandafter\def\csname cv@g3.G4|B2|seed2|TPRdiff_vs_strongest|P4a|ci95_low\endcsname{20.3}
\expandafter\def\csname cvd@g3.G4|B2|seed2|TPRdiff_vs_strongest|P4a|ci95_low\endcsname{300}
\expandafter\def\csname cv@g3.G4|baseline|audioseal_base|B1|FPR_ub95|P1\endcsname{0.00139}
\expandafter\def\csname cvn@g3.G4|baseline|audioseal_base|B1|FPR_ub95|P1\endcsname{3}
\expandafter\def\csname cvd@g3.G4|baseline|audioseal_base|B1|FPR_ub95|P1\endcsname{5{,}559}
\expandafter\def\csname cv@g3.G4|baseline|audioseal_base|B1|FPR_ub95|P2\endcsname{0.00113}
\expandafter\def\csname cvn@g3.G4|baseline|audioseal_base|B1|FPR_ub95|P2\endcsname{2}
\expandafter\def\csname cvd@g3.G4|baseline|audioseal_base|B1|FPR_ub95|P2\endcsname{5{,}559}
\expandafter\def\csname cv@g3.G4|baseline|audioseal_base|B1|FPR_ub95|P3\endcsname{0.00236}
\expandafter\def\csname cvn@g3.G4|baseline|audioseal_base|B1|FPR_ub95|P3\endcsname{7}
\expandafter\def\csname cvd@g3.G4|baseline|audioseal_base|B1|FPR_ub95|P3\endcsname{5{,}559}
\expandafter\def\csname cv@g3.G4|baseline|audioseal_base|B1|FPR_ub95|P4a\endcsname{0.00139}
\expandafter\def\csname cvn@g3.G4|baseline|audioseal_base|B1|FPR_ub95|P4a\endcsname{3}
\expandafter\def\csname cvd@g3.G4|baseline|audioseal_base|B1|FPR_ub95|P4a\endcsname{5{,}559}
\expandafter\def\csname cv@g3.G4|baseline|audioseal_base|B1|TPR_calibrated|P1|appraisal\endcsname{0.99}
\expandafter\def\csname cvn@g3.G4|baseline|audioseal_base|B1|TPR_calibrated|P1|appraisal\endcsname{297}
\expandafter\def\csname cvd@g3.G4|baseline|audioseal_base|B1|TPR_calibrated|P1|appraisal\endcsname{300}
\expandafter\def\csname cv@g3.G4|baseline|audioseal_base|B1|TPR_calibrated|P2|appraisal\endcsname{0.967}
\expandafter\def\csname cvn@g3.G4|baseline|audioseal_base|B1|TPR_calibrated|P2|appraisal\endcsname{290}
\expandafter\def\csname cvd@g3.G4|baseline|audioseal_base|B1|TPR_calibrated|P2|appraisal\endcsname{300}
\expandafter\def\csname cv@g3.G4|baseline|audioseal_base|B1|TPR_calibrated|P3|appraisal\endcsname{0.987}
\expandafter\def\csname cvn@g3.G4|baseline|audioseal_base|B1|TPR_calibrated|P3|appraisal\endcsname{296}
\expandafter\def\csname cvd@g3.G4|baseline|audioseal_base|B1|TPR_calibrated|P3|appraisal\endcsname{300}
\expandafter\def\csname cv@g3.G4|baseline|audioseal_base|B1|TPR_calibrated|P4a|appraisal\endcsname{0.427}
\expandafter\def\csname cvn@g3.G4|baseline|audioseal_base|B1|TPR_calibrated|P4a|appraisal\endcsname{128}
\expandafter\def\csname cvd@g3.G4|baseline|audioseal_base|B1|TPR_calibrated|P4a|appraisal\endcsname{300}
\expandafter\def\csname cv@g3.G4|baseline|audioseal_base|G1|FPR_ub95|P1\endcsname{0.000853}
\expandafter\def\csname cvn@g3.G4|baseline|audioseal_base|G1|FPR_ub95|P1\endcsname{1}
\expandafter\def\csname cvd@g3.G4|baseline|audioseal_base|G1|FPR_ub95|P1\endcsname{5{,}559}
\expandafter\def\csname cv@g3.G4|baseline|audioseal_base|G1|FPR_ub95|P2\endcsname{0.00113}
\expandafter\def\csname cvn@g3.G4|baseline|audioseal_base|G1|FPR_ub95|P2\endcsname{2}
\expandafter\def\csname cvd@g3.G4|baseline|audioseal_base|G1|FPR_ub95|P2\endcsname{5{,}559}
\expandafter\def\csname cv@g3.G4|baseline|audioseal_base|G1|FPR_ub95|P3\endcsname{0.00113}
\expandafter\def\csname cvn@g3.G4|baseline|audioseal_base|G1|FPR_ub95|P3\endcsname{2}
\expandafter\def\csname cvd@g3.G4|baseline|audioseal_base|G1|FPR_ub95|P3\endcsname{5{,}559}
\expandafter\def\csname cv@g3.G4|baseline|audioseal_base|G1|FPR_ub95|P4a\endcsname{0.000853}
\expandafter\def\csname cvn@g3.G4|baseline|audioseal_base|G1|FPR_ub95|P4a\endcsname{1}
\expandafter\def\csname cvd@g3.G4|baseline|audioseal_base|G1|FPR_ub95|P4a\endcsname{5{,}559}
\expandafter\def\csname cv@g3.G4|baseline|audioseal_base|G1|TPR_calibrated|P1|appraisal\endcsname{0.333}
\expandafter\def\csname cvn@g3.G4|baseline|audioseal_base|G1|TPR_calibrated|P1|appraisal\endcsname{100}
\expandafter\def\csname cvd@g3.G4|baseline|audioseal_base|G1|TPR_calibrated|P1|appraisal\endcsname{300}
\expandafter\def\csname cv@g3.G4|baseline|audioseal_base|G1|TPR_calibrated|P2|appraisal\endcsname{0.973}
\expandafter\def\csname cvn@g3.G4|baseline|audioseal_base|G1|TPR_calibrated|P2|appraisal\endcsname{292}
\expandafter\def\csname cvd@g3.G4|baseline|audioseal_base|G1|TPR_calibrated|P2|appraisal\endcsname{300}
\expandafter\def\csname cv@g3.G4|baseline|audioseal_base|G1|TPR_calibrated|P3|appraisal\endcsname{0.44}
\expandafter\def\csname cvn@g3.G4|baseline|audioseal_base|G1|TPR_calibrated|P3|appraisal\endcsname{132}
\expandafter\def\csname cvd@g3.G4|baseline|audioseal_base|G1|TPR_calibrated|P3|appraisal\endcsname{300}
\expandafter\def\csname cv@g3.G4|baseline|audioseal_base|G1|TPR_calibrated|P4a|appraisal\endcsname{0.0467}
\expandafter\def\csname cvn@g3.G4|baseline|audioseal_base|G1|TPR_calibrated|P4a|appraisal\endcsname{14}
\expandafter\def\csname cvd@g3.G4|baseline|audioseal_base|G1|TPR_calibrated|P4a|appraisal\endcsname{300}
\expandafter\def\csname cv@g3.G4|baseline|aware_tol9|B1|FPR_ub95|P1\endcsname{0.00371}
\expandafter\def\csname cvn@g3.G4|baseline|aware_tol9|B1|FPR_ub95|P1\endcsname{13}
\expandafter\def\csname cvd@g3.G4|baseline|aware_tol9|B1|FPR_ub95|P1\endcsname{5{,}559}
\expandafter\def\csname cv@g3.G4|baseline|aware_tol9|B1|FPR_ub95|P2\endcsname{0.00282}
\expandafter\def\csname cvn@g3.G4|baseline|aware_tol9|B1|FPR_ub95|P2\endcsname{9}
\expandafter\def\csname cvd@g3.G4|baseline|aware_tol9|B1|FPR_ub95|P2\endcsname{5{,}559}
\expandafter\def\csname cv@g3.G4|baseline|aware_tol9|B1|FPR_ub95|P3\endcsname{0.00189}
\expandafter\def\csname cvn@g3.G4|baseline|aware_tol9|B1|FPR_ub95|P3\endcsname{5}
\expandafter\def\csname cvd@g3.G4|baseline|aware_tol9|B1|FPR_ub95|P3\endcsname{5{,}559}
\expandafter\def\csname cv@g3.G4|baseline|aware_tol9|B1|FPR_ub95|P4a\endcsname{0.00165}
\expandafter\def\csname cvn@g3.G4|baseline|aware_tol9|B1|FPR_ub95|P4a\endcsname{4}
\expandafter\def\csname cvd@g3.G4|baseline|aware_tol9|B1|FPR_ub95|P4a\endcsname{5{,}559}
\expandafter\def\csname cv@g3.G4|baseline|aware_tol9|B1|TPR_calibrated|P1|appraisal\endcsname{0.36}
\expandafter\def\csname cvn@g3.G4|baseline|aware_tol9|B1|TPR_calibrated|P1|appraisal\endcsname{108}
\expandafter\def\csname cvd@g3.G4|baseline|aware_tol9|B1|TPR_calibrated|P1|appraisal\endcsname{300}
\expandafter\def\csname cv@g3.G4|baseline|aware_tol9|B1|TPR_calibrated|P2|appraisal\endcsname{0.247}
\expandafter\def\csname cvn@g3.G4|baseline|aware_tol9|B1|TPR_calibrated|P2|appraisal\endcsname{74}
\expandafter\def\csname cvd@g3.G4|baseline|aware_tol9|B1|TPR_calibrated|P2|appraisal\endcsname{300}
\expandafter\def\csname cv@g3.G4|baseline|aware_tol9|B1|TPR_calibrated|P3|appraisal\endcsname{0.24}
\expandafter\def\csname cvn@g3.G4|baseline|aware_tol9|B1|TPR_calibrated|P3|appraisal\endcsname{72}
\expandafter\def\csname cvd@g3.G4|baseline|aware_tol9|B1|TPR_calibrated|P3|appraisal\endcsname{300}
\expandafter\def\csname cv@g3.G4|baseline|aware_tol9|B1|TPR_calibrated|P4a|appraisal\endcsname{0.0067}
\expandafter\def\csname cvn@g3.G4|baseline|aware_tol9|B1|TPR_calibrated|P4a|appraisal\endcsname{2}
\expandafter\def\csname cvd@g3.G4|baseline|aware_tol9|B1|TPR_calibrated|P4a|appraisal\endcsname{300}
\expandafter\def\csname cv@g3.G4|baseline|aware_tol9|G1|FPR_ub95|P1\endcsname{0.00458}
\expandafter\def\csname cvn@g3.G4|baseline|aware_tol9|G1|FPR_ub95|P1\endcsname{17}
\expandafter\def\csname cvd@g3.G4|baseline|aware_tol9|G1|FPR_ub95|P1\endcsname{5{,}559}
\expandafter\def\csname cv@g3.G4|baseline|aware_tol9|G1|FPR_ub95|P2\endcsname{0.00236}
\expandafter\def\csname cvn@g3.G4|baseline|aware_tol9|G1|FPR_ub95|P2\endcsname{7}
\expandafter\def\csname cvd@g3.G4|baseline|aware_tol9|G1|FPR_ub95|P2\endcsname{5{,}559}
\expandafter\def\csname cv@g3.G4|baseline|aware_tol9|G1|FPR_ub95|P3\endcsname{0.00165}
\expandafter\def\csname cvn@g3.G4|baseline|aware_tol9|G1|FPR_ub95|P3\endcsname{4}
\expandafter\def\csname cvd@g3.G4|baseline|aware_tol9|G1|FPR_ub95|P3\endcsname{5{,}559}
\expandafter\def\csname cv@g3.G4|baseline|aware_tol9|G1|FPR_ub95|P4a\endcsname{0.00139}
\expandafter\def\csname cvn@g3.G4|baseline|aware_tol9|G1|FPR_ub95|P4a\endcsname{3}
\expandafter\def\csname cvd@g3.G4|baseline|aware_tol9|G1|FPR_ub95|P4a\endcsname{5{,}559}
\expandafter\def\csname cv@g3.G4|baseline|aware_tol9|G1|TPR_calibrated|P1|appraisal\endcsname{0.363}
\expandafter\def\csname cvn@g3.G4|baseline|aware_tol9|G1|TPR_calibrated|P1|appraisal\endcsname{109}
\expandafter\def\csname cvd@g3.G4|baseline|aware_tol9|G1|TPR_calibrated|P1|appraisal\endcsname{300}
\expandafter\def\csname cv@g3.G4|baseline|aware_tol9|G1|TPR_calibrated|P2|appraisal\endcsname{0.277}
\expandafter\def\csname cvn@g3.G4|baseline|aware_tol9|G1|TPR_calibrated|P2|appraisal\endcsname{83}
\expandafter\def\csname cvd@g3.G4|baseline|aware_tol9|G1|TPR_calibrated|P2|appraisal\endcsname{300}
\expandafter\def\csname cv@g3.G4|baseline|aware_tol9|G1|TPR_calibrated|P3|appraisal\endcsname{0.247}
\expandafter\def\csname cvn@g3.G4|baseline|aware_tol9|G1|TPR_calibrated|P3|appraisal\endcsname{74}
\expandafter\def\csname cvd@g3.G4|baseline|aware_tol9|G1|TPR_calibrated|P3|appraisal\endcsname{300}
\expandafter\def\csname cv@g3.G4|baseline|aware_tol9|G1|TPR_calibrated|P4a|appraisal\endcsname{0.0033}
\expandafter\def\csname cvn@g3.G4|baseline|aware_tol9|G1|TPR_calibrated|P4a|appraisal\endcsname{1}
\expandafter\def\csname cvd@g3.G4|baseline|aware_tol9|G1|TPR_calibrated|P4a|appraisal\endcsname{300}
\expandafter\def\csname cv@g3.G4|baseline|perth|B1|FPR_ub95|P1\endcsname{0.000539}
\expandafter\def\csname cvn@g3.G4|baseline|perth|B1|FPR_ub95|P1\endcsname{0}
\expandafter\def\csname cvd@g3.G4|baseline|perth|B1|FPR_ub95|P1\endcsname{5{,}559}
\expandafter\def\csname cv@g3.G4|baseline|perth|B1|FPR_ub95|P2\endcsname{0.00213}
\expandafter\def\csname cvn@g3.G4|baseline|perth|B1|FPR_ub95|P2\endcsname{6}
\expandafter\def\csname cvd@g3.G4|baseline|perth|B1|FPR_ub95|P2\endcsname{5{,}559}
\expandafter\def\csname cv@g3.G4|baseline|perth|B1|FPR_ub95|P3\endcsname{0.00189}
\expandafter\def\csname cvn@g3.G4|baseline|perth|B1|FPR_ub95|P3\endcsname{5}
\expandafter\def\csname cvd@g3.G4|baseline|perth|B1|FPR_ub95|P3\endcsname{5{,}559}
\expandafter\def\csname cv@g3.G4|baseline|perth|B1|FPR_ub95|P4a\endcsname{0.00113}
\expandafter\def\csname cvn@g3.G4|baseline|perth|B1|FPR_ub95|P4a\endcsname{2}
\expandafter\def\csname cvd@g3.G4|baseline|perth|B1|FPR_ub95|P4a\endcsname{5{,}559}
\expandafter\def\csname cv@g3.G4|baseline|perth|B1|TPR_calibrated|P1|appraisal\endcsname{0.85}
\expandafter\def\csname cvn@g3.G4|baseline|perth|B1|TPR_calibrated|P1|appraisal\endcsname{255}
\expandafter\def\csname cvd@g3.G4|baseline|perth|B1|TPR_calibrated|P1|appraisal\endcsname{300}
\expandafter\def\csname cv@g3.G4|baseline|perth|B1|TPR_calibrated|P2|appraisal\endcsname{0.88}
\expandafter\def\csname cvn@g3.G4|baseline|perth|B1|TPR_calibrated|P2|appraisal\endcsname{264}
\expandafter\def\csname cvd@g3.G4|baseline|perth|B1|TPR_calibrated|P2|appraisal\endcsname{300}
\expandafter\def\csname cv@g3.G4|baseline|perth|B1|TPR_calibrated|P3|appraisal\endcsname{0.743}
\expandafter\def\csname cvn@g3.G4|baseline|perth|B1|TPR_calibrated|P3|appraisal\endcsname{223}
\expandafter\def\csname cvd@g3.G4|baseline|perth|B1|TPR_calibrated|P3|appraisal\endcsname{300}
\expandafter\def\csname cv@g3.G4|baseline|perth|B1|TPR_calibrated|P4a|appraisal\endcsname{0.443}
\expandafter\def\csname cvn@g3.G4|baseline|perth|B1|TPR_calibrated|P4a|appraisal\endcsname{133}
\expandafter\def\csname cvd@g3.G4|baseline|perth|B1|TPR_calibrated|P4a|appraisal\endcsname{300}
\expandafter\def\csname cv@g3.G4|baseline|perth|G1|FPR_ub95|P1\endcsname{0.000539}
\expandafter\def\csname cvn@g3.G4|baseline|perth|G1|FPR_ub95|P1\endcsname{0}
\expandafter\def\csname cvd@g3.G4|baseline|perth|G1|FPR_ub95|P1\endcsname{5{,}559}
\expandafter\def\csname cv@g3.G4|baseline|perth|G1|FPR_ub95|P2\endcsname{0.00236}
\expandafter\def\csname cvn@g3.G4|baseline|perth|G1|FPR_ub95|P2\endcsname{7}
\expandafter\def\csname cvd@g3.G4|baseline|perth|G1|FPR_ub95|P2\endcsname{5{,}559}
\expandafter\def\csname cv@g3.G4|baseline|perth|G1|FPR_ub95|P3\endcsname{0.00189}
\expandafter\def\csname cvn@g3.G4|baseline|perth|G1|FPR_ub95|P3\endcsname{5}
\expandafter\def\csname cvd@g3.G4|baseline|perth|G1|FPR_ub95|P3\endcsname{5{,}559}
\expandafter\def\csname cv@g3.G4|baseline|perth|G1|FPR_ub95|P4a\endcsname{0.000539}
\expandafter\def\csname cvn@g3.G4|baseline|perth|G1|FPR_ub95|P4a\endcsname{0}
\expandafter\def\csname cvd@g3.G4|baseline|perth|G1|FPR_ub95|P4a\endcsname{5{,}559}
\expandafter\def\csname cv@g3.G4|baseline|perth|G1|TPR_calibrated|P1|appraisal\endcsname{0.843}
\expandafter\def\csname cvn@g3.G4|baseline|perth|G1|TPR_calibrated|P1|appraisal\endcsname{253}
\expandafter\def\csname cvd@g3.G4|baseline|perth|G1|TPR_calibrated|P1|appraisal\endcsname{300}
\expandafter\def\csname cv@g3.G4|baseline|perth|G1|TPR_calibrated|P2|appraisal\endcsname{0.9}
\expandafter\def\csname cvn@g3.G4|baseline|perth|G1|TPR_calibrated|P2|appraisal\endcsname{270}
\expandafter\def\csname cvd@g3.G4|baseline|perth|G1|TPR_calibrated|P2|appraisal\endcsname{300}
\expandafter\def\csname cv@g3.G4|baseline|perth|G1|TPR_calibrated|P3|appraisal\endcsname{0.75}
\expandafter\def\csname cvn@g3.G4|baseline|perth|G1|TPR_calibrated|P3|appraisal\endcsname{225}
\expandafter\def\csname cvd@g3.G4|baseline|perth|G1|TPR_calibrated|P3|appraisal\endcsname{300}
\expandafter\def\csname cv@g3.G4|baseline|perth|G1|TPR_calibrated|P4a|appraisal\endcsname{0.413}
\expandafter\def\csname cvn@g3.G4|baseline|perth|G1|TPR_calibrated|P4a|appraisal\endcsname{124}
\expandafter\def\csname cvd@g3.G4|baseline|perth|G1|TPR_calibrated|P4a|appraisal\endcsname{300}
\expandafter\def\csname cv@g3.G4|strongest_baseline|P1\endcsname{audioseal_base|B1}
\expandafter\def\csname cvn@g3.G4|strongest_baseline|P1\endcsname{300}
\expandafter\def\csname cvd@g3.G4|strongest_baseline|P1\endcsname{300}
\expandafter\def\csname cv@g3.G4|strongest_baseline|P2\endcsname{audioseal_base|G1}
\expandafter\def\csname cvn@g3.G4|strongest_baseline|P2\endcsname{298}
\expandafter\def\csname cvd@g3.G4|strongest_baseline|P2\endcsname{300}
\expandafter\def\csname cv@g3.G4|strongest_baseline|P3\endcsname{audioseal_base|B1}
\expandafter\def\csname cvn@g3.G4|strongest_baseline|P3\endcsname{299}
\expandafter\def\csname cvd@g3.G4|strongest_baseline|P3\endcsname{300}
\expandafter\def\csname cv@g3.G4|strongest_baseline|P4a\endcsname{audioseal_base|B1}
\expandafter\def\csname cvn@g3.G4|strongest_baseline|P4a\endcsname{139}
\expandafter\def\csname cvd@g3.G4|strongest_baseline|P4a\endcsname{300}
\expandafter\def\csname cv@g3.G4|verdict\endcsname{negative (B2 TPR < 0.90 on a held-out family)}
\expandafter\def\csname cv@g3.G4|verdict_amend4\endcsname{negative (B2 TPR < 0.90 on a held-out family)}
\expandafter\def\csname cv@g3.xhost51962|audioseal_base|rows_identical\endcsname{1}
\expandafter\def\csname cvn@g3.xhost51962|audioseal_base|rows_identical\endcsname{10}
\expandafter\def\csname cvd@g3.xhost51962|audioseal_base|rows_identical\endcsname{10}
\expandafter\def\csname cv@g3.xhost51962|aware_tol9|rows_identical\endcsname{1}
\expandafter\def\csname cvn@g3.xhost51962|aware_tol9|rows_identical\endcsname{10}
\expandafter\def\csname cvd@g3.xhost51962|aware_tol9|rows_identical\endcsname{10}
\expandafter\def\csname cv@g3.xhost51962|b2_seed1|rows_identical\endcsname{1}
\expandafter\def\csname cvn@g3.xhost51962|b2_seed1|rows_identical\endcsname{10}
\expandafter\def\csname cvd@g3.xhost51962|b2_seed1|rows_identical\endcsname{10}
\expandafter\def\csname cv@g3.xhost51962|b2_seed2|rows_identical\endcsname{1}
\expandafter\def\csname cvn@g3.xhost51962|b2_seed2|rows_identical\endcsname{10}
\expandafter\def\csname cvd@g3.xhost51962|b2_seed2|rows_identical\endcsname{10}
\expandafter\def\csname cv@g3.xhost51962|masknet|rows_identical\endcsname{1}
\expandafter\def\csname cvn@g3.xhost51962|masknet|rows_identical\endcsname{10}
\expandafter\def\csname cvd@g3.xhost51962|masknet|rows_identical\endcsname{10}
\expandafter\def\csname cv@g3.xhost51962|perth|rows_identical\endcsname{1}
\expandafter\def\csname cvn@g3.xhost51962|perth|rows_identical\endcsname{10}
\expandafter\def\csname cvd@g3.xhost51962|perth|rows_identical\endcsname{10}
\expandafter\def\csname cv@g3.xhost|audioseal_base|b1_overlap_rows_identical\endcsname{1}
\expandafter\def\csname cvn@g3.xhost|audioseal_base|b1_overlap_rows_identical\endcsname{6{,}276}
\expandafter\def\csname cvd@g3.xhost|audioseal_base|b1_overlap_rows_identical\endcsname{6{,}276}
\expandafter\def\csname cv@g3.xhost|audioseal_base|rows_identical\endcsname{1}
\expandafter\def\csname cvn@g3.xhost|audioseal_base|rows_identical\endcsname{10}
\expandafter\def\csname cvd@g3.xhost|audioseal_base|rows_identical\endcsname{10}
\expandafter\def\csname cv@g3.xhost|aware_tol9|rows_identical\endcsname{1}
\expandafter\def\csname cvn@g3.xhost|aware_tol9|rows_identical\endcsname{10}
\expandafter\def\csname cvd@g3.xhost|aware_tol9|rows_identical\endcsname{10}
\expandafter\def\csname cv@g3.xhost|b2_seed1|rows_identical\endcsname{1}
\expandafter\def\csname cvn@g3.xhost|b2_seed1|rows_identical\endcsname{10}
\expandafter\def\csname cvd@g3.xhost|b2_seed1|rows_identical\endcsname{10}
\expandafter\def\csname cv@g3.xhost|b2_seed2|rows_identical\endcsname{1}
\expandafter\def\csname cvn@g3.xhost|b2_seed2|rows_identical\endcsname{10}
\expandafter\def\csname cvd@g3.xhost|b2_seed2|rows_identical\endcsname{10}
\expandafter\def\csname cv@g3.xhost|masknet|rows_identical\endcsname{1}
\expandafter\def\csname cvn@g3.xhost|masknet|rows_identical\endcsname{10}
\expandafter\def\csname cvd@g3.xhost|masknet|rows_identical\endcsname{10}
\expandafter\def\csname cv@g3.xhost|perth|rows_identical\endcsname{1}
\expandafter\def\csname cvn@g3.xhost|perth|rows_identical\endcsname{10}
\expandafter\def\csname cvd@g3.xhost|perth|rows_identical\endcsname{10}
\expandafter\def\csname cv@g3.xhost|shard_reruns|rows_identical\endcsname{1}
\expandafter\def\csname cvn@g3.xhost|shard_reruns|rows_identical\endcsname{20{,}399}
\expandafter\def\csname cvd@g3.xhost|shard_reruns|rows_identical\endcsname{20{,}399}
\expandafter\def\csname cv@gs.fires\endcsname{False}
\expandafter\def\csname cv@gs.payload|any_pass\endcsname{False}
\expandafter\def\csname cv@gs.payload|audioseal_base|P1+A|fp\endcsname{3}
\expandafter\def\csname cvn@gs.payload|audioseal_base|P1+A|fp\endcsname{3}
\expandafter\def\csname cvd@gs.payload|audioseal_base|P1+A|fp\endcsname{5{,}559}
\expandafter\def\csname cv@gs.payload|audioseal_base|P1+A|tpr\endcsname{0}
\expandafter\def\csname cvn@gs.payload|audioseal_base|P1+A|tpr\endcsname{0}
\expandafter\def\csname cvd@gs.payload|audioseal_base|P1+A|tpr\endcsname{300}
\expandafter\def\csname cv@gs.payload|audioseal_base|P1|fp\endcsname{1}
\expandafter\def\csname cvn@gs.payload|audioseal_base|P1|fp\endcsname{1}
\expandafter\def\csname cvd@gs.payload|audioseal_base|P1|fp\endcsname{5{,}559}
\expandafter\def\csname cv@gs.payload|audioseal_base|P1|tpr\endcsname{0}
\expandafter\def\csname cvn@gs.payload|audioseal_base|P1|tpr\endcsname{0}
\expandafter\def\csname cvd@gs.payload|audioseal_base|P1|tpr\endcsname{300}
\expandafter\def\csname cv@gs.payload|audioseal_base|P2+A|fp\endcsname{4}
\expandafter\def\csname cvn@gs.payload|audioseal_base|P2+A|fp\endcsname{4}
\expandafter\def\csname cvd@gs.payload|audioseal_base|P2+A|fp\endcsname{5{,}559}
\expandafter\def\csname cv@gs.payload|audioseal_base|P2+A|tpr\endcsname{0}
\expandafter\def\csname cvn@gs.payload|audioseal_base|P2+A|tpr\endcsname{0}
\expandafter\def\csname cvd@gs.payload|audioseal_base|P2+A|tpr\endcsname{300}
\expandafter\def\csname cv@gs.payload|audioseal_base|P2|fp\endcsname{1}
\expandafter\def\csname cvn@gs.payload|audioseal_base|P2|fp\endcsname{1}
\expandafter\def\csname cvd@gs.payload|audioseal_base|P2|fp\endcsname{5{,}559}
\expandafter\def\csname cv@gs.payload|audioseal_base|P2|tpr\endcsname{0.18}
\expandafter\def\csname cvn@gs.payload|audioseal_base|P2|tpr\endcsname{54}
\expandafter\def\csname cvd@gs.payload|audioseal_base|P2|tpr\endcsname{300}
\expandafter\def\csname cv@gs.payload|audioseal_base|P3+A|fp\endcsname{0}
\expandafter\def\csname cvn@gs.payload|audioseal_base|P3+A|fp\endcsname{0}
\expandafter\def\csname cvd@gs.payload|audioseal_base|P3+A|fp\endcsname{5{,}559}
\expandafter\def\csname cv@gs.payload|audioseal_base|P3+A|tpr\endcsname{0}
\expandafter\def\csname cvn@gs.payload|audioseal_base|P3+A|tpr\endcsname{0}
\expandafter\def\csname cvd@gs.payload|audioseal_base|P3+A|tpr\endcsname{300}
\expandafter\def\csname cv@gs.payload|audioseal_base|P3|fp\endcsname{9}
\expandafter\def\csname cvn@gs.payload|audioseal_base|P3|fp\endcsname{9}
\expandafter\def\csname cvd@gs.payload|audioseal_base|P3|fp\endcsname{5{,}559}
\expandafter\def\csname cv@gs.payload|audioseal_base|P3|tpr\endcsname{0}
\expandafter\def\csname cvn@gs.payload|audioseal_base|P3|tpr\endcsname{0}
\expandafter\def\csname cvd@gs.payload|audioseal_base|P3|tpr\endcsname{300}
\expandafter\def\csname cv@gs.payload|audioseal_base|P4a+A|fp\endcsname{1}
\expandafter\def\csname cvn@gs.payload|audioseal_base|P4a+A|fp\endcsname{1}
\expandafter\def\csname cvd@gs.payload|audioseal_base|P4a+A|fp\endcsname{5{,}559}
\expandafter\def\csname cv@gs.payload|audioseal_base|P4a+A|tpr\endcsname{0}
\expandafter\def\csname cvn@gs.payload|audioseal_base|P4a+A|tpr\endcsname{0}
\expandafter\def\csname cvd@gs.payload|audioseal_base|P4a+A|tpr\endcsname{300}
\expandafter\def\csname cv@gs.payload|audioseal_base|P4a|fp\endcsname{1}
\expandafter\def\csname cvn@gs.payload|audioseal_base|P4a|fp\endcsname{1}
\expandafter\def\csname cvd@gs.payload|audioseal_base|P4a|fp\endcsname{5{,}559}
\expandafter\def\csname cv@gs.payload|audioseal_base|P4a|tpr\endcsname{0}
\expandafter\def\csname cvn@gs.payload|audioseal_base|P4a|tpr\endcsname{0}
\expandafter\def\csname cvd@gs.payload|audioseal_base|P4a|tpr\endcsname{300}
\expandafter\def\csname cv@gs.payload|audioseal_base|no_NI_setting\endcsname{False}
\expandafter\def\csname cv@gs.payload|audioseal_base|passes\endcsname{False}
\expandafter\def\csname cv@gs.payload|audioseal_base|setting\endcsname{alpha 0.5}
\expandafter\def\csname cv@gs.payload|audioseal_streaming|P1+A|fp\endcsname{0}
\expandafter\def\csname cvn@gs.payload|audioseal_streaming|P1+A|fp\endcsname{0}
\expandafter\def\csname cvd@gs.payload|audioseal_streaming|P1+A|fp\endcsname{5{,}559}
\expandafter\def\csname cv@gs.payload|audioseal_streaming|P1+A|tpr\endcsname{0}
\expandafter\def\csname cvn@gs.payload|audioseal_streaming|P1+A|tpr\endcsname{0}
\expandafter\def\csname cvd@gs.payload|audioseal_streaming|P1+A|tpr\endcsname{300}
\expandafter\def\csname cv@gs.payload|audioseal_streaming|P1|fp\endcsname{1}
\expandafter\def\csname cvn@gs.payload|audioseal_streaming|P1|fp\endcsname{1}
\expandafter\def\csname cvd@gs.payload|audioseal_streaming|P1|fp\endcsname{5{,}559}
\expandafter\def\csname cv@gs.payload|audioseal_streaming|P1|tpr\endcsname{0}
\expandafter\def\csname cvn@gs.payload|audioseal_streaming|P1|tpr\endcsname{0}
\expandafter\def\csname cvd@gs.payload|audioseal_streaming|P1|tpr\endcsname{300}
\expandafter\def\csname cv@gs.payload|audioseal_streaming|P2+A|fp\endcsname{1}
\expandafter\def\csname cvn@gs.payload|audioseal_streaming|P2+A|fp\endcsname{1}
\expandafter\def\csname cvd@gs.payload|audioseal_streaming|P2+A|fp\endcsname{5{,}559}
\expandafter\def\csname cv@gs.payload|audioseal_streaming|P2+A|tpr\endcsname{0}
\expandafter\def\csname cvn@gs.payload|audioseal_streaming|P2+A|tpr\endcsname{0}
\expandafter\def\csname cvd@gs.payload|audioseal_streaming|P2+A|tpr\endcsname{300}
\expandafter\def\csname cv@gs.payload|audioseal_streaming|P2|fp\endcsname{0}
\expandafter\def\csname cvn@gs.payload|audioseal_streaming|P2|fp\endcsname{0}
\expandafter\def\csname cvd@gs.payload|audioseal_streaming|P2|fp\endcsname{5{,}559}
\expandafter\def\csname cv@gs.payload|audioseal_streaming|P2|tpr\endcsname{0.0967}
\expandafter\def\csname cvn@gs.payload|audioseal_streaming|P2|tpr\endcsname{29}
\expandafter\def\csname cvd@gs.payload|audioseal_streaming|P2|tpr\endcsname{300}
\expandafter\def\csname cv@gs.payload|audioseal_streaming|P3+A|fp\endcsname{3}
\expandafter\def\csname cvn@gs.payload|audioseal_streaming|P3+A|fp\endcsname{3}
\expandafter\def\csname cvd@gs.payload|audioseal_streaming|P3+A|fp\endcsname{5{,}559}
\expandafter\def\csname cv@gs.payload|audioseal_streaming|P3+A|tpr\endcsname{0}
\expandafter\def\csname cvn@gs.payload|audioseal_streaming|P3+A|tpr\endcsname{0}
\expandafter\def\csname cvd@gs.payload|audioseal_streaming|P3+A|tpr\endcsname{300}
\expandafter\def\csname cv@gs.payload|audioseal_streaming|P3|fp\endcsname{3}
\expandafter\def\csname cvn@gs.payload|audioseal_streaming|P3|fp\endcsname{3}
\expandafter\def\csname cvd@gs.payload|audioseal_streaming|P3|fp\endcsname{5{,}559}
\expandafter\def\csname cv@gs.payload|audioseal_streaming|P3|tpr\endcsname{0}
\expandafter\def\csname cvn@gs.payload|audioseal_streaming|P3|tpr\endcsname{0}
\expandafter\def\csname cvd@gs.payload|audioseal_streaming|P3|tpr\endcsname{300}
\expandafter\def\csname cv@gs.payload|audioseal_streaming|P4a+A|fp\endcsname{2}
\expandafter\def\csname cvn@gs.payload|audioseal_streaming|P4a+A|fp\endcsname{2}
\expandafter\def\csname cvd@gs.payload|audioseal_streaming|P4a+A|fp\endcsname{5{,}559}
\expandafter\def\csname cv@gs.payload|audioseal_streaming|P4a+A|tpr\endcsname{0}
\expandafter\def\csname cvn@gs.payload|audioseal_streaming|P4a+A|tpr\endcsname{0}
\expandafter\def\csname cvd@gs.payload|audioseal_streaming|P4a+A|tpr\endcsname{300}
\expandafter\def\csname cv@gs.payload|audioseal_streaming|P4a|fp\endcsname{3}
\expandafter\def\csname cvn@gs.payload|audioseal_streaming|P4a|fp\endcsname{3}
\expandafter\def\csname cvd@gs.payload|audioseal_streaming|P4a|fp\endcsname{5{,}559}
\expandafter\def\csname cv@gs.payload|audioseal_streaming|P4a|tpr\endcsname{0}
\expandafter\def\csname cvn@gs.payload|audioseal_streaming|P4a|tpr\endcsname{0}
\expandafter\def\csname cvd@gs.payload|audioseal_streaming|P4a|tpr\endcsname{300}
\expandafter\def\csname cv@gs.payload|audioseal_streaming|no_NI_setting\endcsname{False}
\expandafter\def\csname cv@gs.payload|audioseal_streaming|passes\endcsname{False}
\expandafter\def\csname cv@gs.payload|audioseal_streaming|setting\endcsname{alpha 0.5}
\expandafter\def\csname cv@gs.payload|aware|P1+A|fp\endcsname{0}
\expandafter\def\csname cvn@gs.payload|aware|P1+A|fp\endcsname{0}
\expandafter\def\csname cvd@gs.payload|aware|P1+A|fp\endcsname{5{,}559}
\expandafter\def\csname cv@gs.payload|aware|P1+A|tpr\endcsname{0.523}
\expandafter\def\csname cvn@gs.payload|aware|P1+A|tpr\endcsname{157}
\expandafter\def\csname cvd@gs.payload|aware|P1+A|tpr\endcsname{300}
\expandafter\def\csname cv@gs.payload|aware|P1|fp\endcsname{1}
\expandafter\def\csname cvn@gs.payload|aware|P1|fp\endcsname{1}
\expandafter\def\csname cvd@gs.payload|aware|P1|fp\endcsname{5{,}559}
\expandafter\def\csname cv@gs.payload|aware|P1|tpr\endcsname{0.547}
\expandafter\def\csname cvn@gs.payload|aware|P1|tpr\endcsname{164}
\expandafter\def\csname cvd@gs.payload|aware|P1|tpr\endcsname{300}
\expandafter\def\csname cv@gs.payload|aware|P2+A|fp\endcsname{1}
\expandafter\def\csname cvn@gs.payload|aware|P2+A|fp\endcsname{1}
\expandafter\def\csname cvd@gs.payload|aware|P2+A|fp\endcsname{5{,}559}
\expandafter\def\csname cv@gs.payload|aware|P2+A|tpr\endcsname{0.43}
\expandafter\def\csname cvn@gs.payload|aware|P2+A|tpr\endcsname{129}
\expandafter\def\csname cvd@gs.payload|aware|P2+A|tpr\endcsname{300}
\expandafter\def\csname cv@gs.payload|aware|P2|fp\endcsname{2}
\expandafter\def\csname cvn@gs.payload|aware|P2|fp\endcsname{2}
\expandafter\def\csname cvd@gs.payload|aware|P2|fp\endcsname{5{,}559}
\expandafter\def\csname cv@gs.payload|aware|P2|tpr\endcsname{0.5}
\expandafter\def\csname cvn@gs.payload|aware|P2|tpr\endcsname{150}
\expandafter\def\csname cvd@gs.payload|aware|P2|tpr\endcsname{300}
\expandafter\def\csname cv@gs.payload|aware|P3+A|fp\endcsname{1}
\expandafter\def\csname cvn@gs.payload|aware|P3+A|fp\endcsname{1}
\expandafter\def\csname cvd@gs.payload|aware|P3+A|fp\endcsname{5{,}559}
\expandafter\def\csname cv@gs.payload|aware|P3+A|tpr\endcsname{0.493}
\expandafter\def\csname cvn@gs.payload|aware|P3+A|tpr\endcsname{148}
\expandafter\def\csname cvd@gs.payload|aware|P3+A|tpr\endcsname{300}
\expandafter\def\csname cv@gs.payload|aware|P3|fp\endcsname{7}
\expandafter\def\csname cvn@gs.payload|aware|P3|fp\endcsname{7}
\expandafter\def\csname cvd@gs.payload|aware|P3|fp\endcsname{5{,}559}
\expandafter\def\csname cv@gs.payload|aware|P3|tpr\endcsname{0.713}
\expandafter\def\csname cvn@gs.payload|aware|P3|tpr\endcsname{214}
\expandafter\def\csname cvd@gs.payload|aware|P3|tpr\endcsname{300}
\expandafter\def\csname cv@gs.payload|aware|P4a+A|fp\endcsname{2}
\expandafter\def\csname cvn@gs.payload|aware|P4a+A|fp\endcsname{2}
\expandafter\def\csname cvd@gs.payload|aware|P4a+A|fp\endcsname{5{,}559}
\expandafter\def\csname cv@gs.payload|aware|P4a+A|tpr\endcsname{0.193}
\expandafter\def\csname cvn@gs.payload|aware|P4a+A|tpr\endcsname{58}
\expandafter\def\csname cvd@gs.payload|aware|P4a+A|tpr\endcsname{300}
\expandafter\def\csname cv@gs.payload|aware|P4a|fp\endcsname{4}
\expandafter\def\csname cvn@gs.payload|aware|P4a|fp\endcsname{4}
\expandafter\def\csname cvd@gs.payload|aware|P4a|fp\endcsname{5{,}559}
\expandafter\def\csname cv@gs.payload|aware|P4a|tpr\endcsname{0.353}
\expandafter\def\csname cvn@gs.payload|aware|P4a|tpr\endcsname{106}
\expandafter\def\csname cvd@gs.payload|aware|P4a|tpr\endcsname{300}
\expandafter\def\csname cv@gs.payload|aware|no_NI_setting\endcsname{False}
\expandafter\def\csname cv@gs.payload|aware|passes\endcsname{False}
\expandafter\def\csname cv@gs.payload|aware|setting\endcsname{tolerance_db 9}
\expandafter\def\csname cv@gs.payload|craw|no_NI_setting\endcsname{True}
\expandafter\def\csname cv@gs.payload|craw|passes\endcsname{False}
\expandafter\def\csname cv@gs.payload|craw|setting\endcsname{none}
\expandafter\def\csname cv@gs.payload|timbre|no_NI_setting\endcsname{True}
\expandafter\def\csname cv@gs.payload|timbre|passes\endcsname{False}
\expandafter\def\csname cv@gs.payload|timbre|setting\endcsname{none}
\expandafter\def\csname cv@gs.presence|any_pass\endcsname{False}
\expandafter\def\csname cv@gs.presence|audioseal_base|P1+A|fp\endcsname{11}
\expandafter\def\csname cvn@gs.presence|audioseal_base|P1+A|fp\endcsname{11}
\expandafter\def\csname cvd@gs.presence|audioseal_base|P1+A|fp\endcsname{5{,}559}
\expandafter\def\csname cv@gs.presence|audioseal_base|P1+A|tpr\endcsname{0.0233}
\expandafter\def\csname cvn@gs.presence|audioseal_base|P1+A|tpr\endcsname{7}
\expandafter\def\csname cvd@gs.presence|audioseal_base|P1+A|tpr\endcsname{300}
\expandafter\def\csname cv@gs.presence|audioseal_base|P1|fp\endcsname{1}
\expandafter\def\csname cvn@gs.presence|audioseal_base|P1|fp\endcsname{1}
\expandafter\def\csname cvd@gs.presence|audioseal_base|P1|fp\endcsname{5{,}559}
\expandafter\def\csname cv@gs.presence|audioseal_base|P1|tpr\endcsname{0.333}
\expandafter\def\csname cvn@gs.presence|audioseal_base|P1|tpr\endcsname{100}
\expandafter\def\csname cvd@gs.presence|audioseal_base|P1|tpr\endcsname{300}
\expandafter\def\csname cv@gs.presence|audioseal_base|P2+A|fp\endcsname{3}
\expandafter\def\csname cvn@gs.presence|audioseal_base|P2+A|fp\endcsname{3}
\expandafter\def\csname cvd@gs.presence|audioseal_base|P2+A|fp\endcsname{5{,}559}
\expandafter\def\csname cv@gs.presence|audioseal_base|P2+A|tpr\endcsname{0.0267}
\expandafter\def\csname cvn@gs.presence|audioseal_base|P2+A|tpr\endcsname{8}
\expandafter\def\csname cvd@gs.presence|audioseal_base|P2+A|tpr\endcsname{300}
\expandafter\def\csname cv@gs.presence|audioseal_base|P2|fp\endcsname{2}
\expandafter\def\csname cvn@gs.presence|audioseal_base|P2|fp\endcsname{2}
\expandafter\def\csname cvd@gs.presence|audioseal_base|P2|fp\endcsname{5{,}559}
\expandafter\def\csname cv@gs.presence|audioseal_base|P2|tpr\endcsname{0.973}
\expandafter\def\csname cvn@gs.presence|audioseal_base|P2|tpr\endcsname{292}
\expandafter\def\csname cvd@gs.presence|audioseal_base|P2|tpr\endcsname{300}
\expandafter\def\csname cv@gs.presence|audioseal_base|P3+A|fp\endcsname{1}
\expandafter\def\csname cvn@gs.presence|audioseal_base|P3+A|fp\endcsname{1}
\expandafter\def\csname cvd@gs.presence|audioseal_base|P3+A|fp\endcsname{5{,}559}
\expandafter\def\csname cv@gs.presence|audioseal_base|P3+A|tpr\endcsname{0.0133}
\expandafter\def\csname cvn@gs.presence|audioseal_base|P3+A|tpr\endcsname{4}
\expandafter\def\csname cvd@gs.presence|audioseal_base|P3+A|tpr\endcsname{300}
\expandafter\def\csname cv@gs.presence|audioseal_base|P3|fp\endcsname{2}
\expandafter\def\csname cvn@gs.presence|audioseal_base|P3|fp\endcsname{2}
\expandafter\def\csname cvd@gs.presence|audioseal_base|P3|fp\endcsname{5{,}559}
\expandafter\def\csname cv@gs.presence|audioseal_base|P3|tpr\endcsname{0.44}
\expandafter\def\csname cvn@gs.presence|audioseal_base|P3|tpr\endcsname{132}
\expandafter\def\csname cvd@gs.presence|audioseal_base|P3|tpr\endcsname{300}
\expandafter\def\csname cv@gs.presence|audioseal_base|P4a+A|fp\endcsname{3}
\expandafter\def\csname cvn@gs.presence|audioseal_base|P4a+A|fp\endcsname{3}
\expandafter\def\csname cvd@gs.presence|audioseal_base|P4a+A|fp\endcsname{5{,}559}
\expandafter\def\csname cv@gs.presence|audioseal_base|P4a+A|tpr\endcsname{0}
\expandafter\def\csname cvn@gs.presence|audioseal_base|P4a+A|tpr\endcsname{0}
\expandafter\def\csname cvd@gs.presence|audioseal_base|P4a+A|tpr\endcsname{300}
\expandafter\def\csname cv@gs.presence|audioseal_base|P4a|fp\endcsname{1}
\expandafter\def\csname cvn@gs.presence|audioseal_base|P4a|fp\endcsname{1}
\expandafter\def\csname cvd@gs.presence|audioseal_base|P4a|fp\endcsname{5{,}559}
\expandafter\def\csname cv@gs.presence|audioseal_base|P4a|tpr\endcsname{0.0467}
\expandafter\def\csname cvn@gs.presence|audioseal_base|P4a|tpr\endcsname{14}
\expandafter\def\csname cvd@gs.presence|audioseal_base|P4a|tpr\endcsname{300}
\expandafter\def\csname cv@gs.presence|audioseal_base|no_NI_setting\endcsname{False}
\expandafter\def\csname cv@gs.presence|audioseal_base|passes\endcsname{False}
\expandafter\def\csname cv@gs.presence|audioseal_base|setting\endcsname{alpha 1.0}
\expandafter\def\csname cv@gs.presence|audioseal_streaming|P1+A|fp\endcsname{8}
\expandafter\def\csname cvn@gs.presence|audioseal_streaming|P1+A|fp\endcsname{8}
\expandafter\def\csname cvd@gs.presence|audioseal_streaming|P1+A|fp\endcsname{5{,}559}
\expandafter\def\csname cv@gs.presence|audioseal_streaming|P1+A|tpr\endcsname{0.0033}
\expandafter\def\csname cvn@gs.presence|audioseal_streaming|P1+A|tpr\endcsname{1}
\expandafter\def\csname cvd@gs.presence|audioseal_streaming|P1+A|tpr\endcsname{300}
\expandafter\def\csname cv@gs.presence|audioseal_streaming|P1|fp\endcsname{5}
\expandafter\def\csname cvn@gs.presence|audioseal_streaming|P1|fp\endcsname{5}
\expandafter\def\csname cvd@gs.presence|audioseal_streaming|P1|fp\endcsname{5{,}559}
\expandafter\def\csname cv@gs.presence|audioseal_streaming|P1|tpr\endcsname{0}
\expandafter\def\csname cvn@gs.presence|audioseal_streaming|P1|tpr\endcsname{0}
\expandafter\def\csname cvd@gs.presence|audioseal_streaming|P1|tpr\endcsname{300}
\expandafter\def\csname cv@gs.presence|audioseal_streaming|P2+A|fp\endcsname{17}
\expandafter\def\csname cvn@gs.presence|audioseal_streaming|P2+A|fp\endcsname{17}
\expandafter\def\csname cvd@gs.presence|audioseal_streaming|P2+A|fp\endcsname{5{,}559}
\expandafter\def\csname cv@gs.presence|audioseal_streaming|P2+A|tpr\endcsname{0}
\expandafter\def\csname cvn@gs.presence|audioseal_streaming|P2+A|tpr\endcsname{0}
\expandafter\def\csname cvd@gs.presence|audioseal_streaming|P2+A|tpr\endcsname{300}
\expandafter\def\csname cv@gs.presence|audioseal_streaming|P2|fp\endcsname{1}
\expandafter\def\csname cvn@gs.presence|audioseal_streaming|P2|fp\endcsname{1}
\expandafter\def\csname cvd@gs.presence|audioseal_streaming|P2|fp\endcsname{5{,}559}
\expandafter\def\csname cv@gs.presence|audioseal_streaming|P2|tpr\endcsname{0.263}
\expandafter\def\csname cvn@gs.presence|audioseal_streaming|P2|tpr\endcsname{79}
\expandafter\def\csname cvd@gs.presence|audioseal_streaming|P2|tpr\endcsname{300}
\expandafter\def\csname cv@gs.presence|audioseal_streaming|P3+A|fp\endcsname{0}
\expandafter\def\csname cvn@gs.presence|audioseal_streaming|P3+A|fp\endcsname{0}
\expandafter\def\csname cvd@gs.presence|audioseal_streaming|P3+A|fp\endcsname{5{,}559}
\expandafter\def\csname cv@gs.presence|audioseal_streaming|P3+A|tpr\endcsname{0}
\expandafter\def\csname cvn@gs.presence|audioseal_streaming|P3+A|tpr\endcsname{0}
\expandafter\def\csname cvd@gs.presence|audioseal_streaming|P3+A|tpr\endcsname{300}
\expandafter\def\csname cv@gs.presence|audioseal_streaming|P3|fp\endcsname{4}
\expandafter\def\csname cvn@gs.presence|audioseal_streaming|P3|fp\endcsname{4}
\expandafter\def\csname cvd@gs.presence|audioseal_streaming|P3|fp\endcsname{5{,}559}
\expandafter\def\csname cv@gs.presence|audioseal_streaming|P3|tpr\endcsname{0}
\expandafter\def\csname cvn@gs.presence|audioseal_streaming|P3|tpr\endcsname{0}
\expandafter\def\csname cvd@gs.presence|audioseal_streaming|P3|tpr\endcsname{300}
\expandafter\def\csname cv@gs.presence|audioseal_streaming|P4a+A|fp\endcsname{1}
\expandafter\def\csname cvn@gs.presence|audioseal_streaming|P4a+A|fp\endcsname{1}
\expandafter\def\csname cvd@gs.presence|audioseal_streaming|P4a+A|fp\endcsname{5{,}559}
\expandafter\def\csname cv@gs.presence|audioseal_streaming|P4a+A|tpr\endcsname{0.0033}
\expandafter\def\csname cvn@gs.presence|audioseal_streaming|P4a+A|tpr\endcsname{1}
\expandafter\def\csname cvd@gs.presence|audioseal_streaming|P4a+A|tpr\endcsname{300}
\expandafter\def\csname cv@gs.presence|audioseal_streaming|P4a|fp\endcsname{2}
\expandafter\def\csname cvn@gs.presence|audioseal_streaming|P4a|fp\endcsname{2}
\expandafter\def\csname cvd@gs.presence|audioseal_streaming|P4a|fp\endcsname{5{,}559}
\expandafter\def\csname cv@gs.presence|audioseal_streaming|P4a|tpr\endcsname{0}
\expandafter\def\csname cvn@gs.presence|audioseal_streaming|P4a|tpr\endcsname{0}
\expandafter\def\csname cvd@gs.presence|audioseal_streaming|P4a|tpr\endcsname{300}
\expandafter\def\csname cv@gs.presence|audioseal_streaming|no_NI_setting\endcsname{False}
\expandafter\def\csname cv@gs.presence|audioseal_streaming|passes\endcsname{False}
\expandafter\def\csname cv@gs.presence|audioseal_streaming|setting\endcsname{alpha 0.5}
\expandafter\def\csname cv@gs.presence|aware|P1+A|fp\endcsname{5}
\expandafter\def\csname cvn@gs.presence|aware|P1+A|fp\endcsname{5}
\expandafter\def\csname cvd@gs.presence|aware|P1+A|fp\endcsname{5{,}559}
\expandafter\def\csname cv@gs.presence|aware|P1+A|tpr\endcsname{0.277}
\expandafter\def\csname cvn@gs.presence|aware|P1+A|tpr\endcsname{83}
\expandafter\def\csname cvd@gs.presence|aware|P1+A|tpr\endcsname{300}
\expandafter\def\csname cv@gs.presence|aware|P1|fp\endcsname{17}
\expandafter\def\csname cvn@gs.presence|aware|P1|fp\endcsname{17}
\expandafter\def\csname cvd@gs.presence|aware|P1|fp\endcsname{5{,}559}
\expandafter\def\csname cv@gs.presence|aware|P1|tpr\endcsname{0.363}
\expandafter\def\csname cvn@gs.presence|aware|P1|tpr\endcsname{109}
\expandafter\def\csname cvd@gs.presence|aware|P1|tpr\endcsname{300}
\expandafter\def\csname cv@gs.presence|aware|P2+A|fp\endcsname{7}
\expandafter\def\csname cvn@gs.presence|aware|P2+A|fp\endcsname{7}
\expandafter\def\csname cvd@gs.presence|aware|P2+A|fp\endcsname{5{,}559}
\expandafter\def\csname cv@gs.presence|aware|P2+A|tpr\endcsname{0.16}
\expandafter\def\csname cvn@gs.presence|aware|P2+A|tpr\endcsname{48}
\expandafter\def\csname cvd@gs.presence|aware|P2+A|tpr\endcsname{300}
\expandafter\def\csname cv@gs.presence|aware|P2|fp\endcsname{7}
\expandafter\def\csname cvn@gs.presence|aware|P2|fp\endcsname{7}
\expandafter\def\csname cvd@gs.presence|aware|P2|fp\endcsname{5{,}559}
\expandafter\def\csname cv@gs.presence|aware|P2|tpr\endcsname{0.277}
\expandafter\def\csname cvn@gs.presence|aware|P2|tpr\endcsname{83}
\expandafter\def\csname cvd@gs.presence|aware|P2|tpr\endcsname{300}
\expandafter\def\csname cv@gs.presence|aware|P3+A|fp\endcsname{5}
\expandafter\def\csname cvn@gs.presence|aware|P3+A|fp\endcsname{5}
\expandafter\def\csname cvd@gs.presence|aware|P3+A|fp\endcsname{5{,}559}
\expandafter\def\csname cv@gs.presence|aware|P3+A|tpr\endcsname{0.197}
\expandafter\def\csname cvn@gs.presence|aware|P3+A|tpr\endcsname{59}
\expandafter\def\csname cvd@gs.presence|aware|P3+A|tpr\endcsname{300}
\expandafter\def\csname cv@gs.presence|aware|P3|fp\endcsname{4}
\expandafter\def\csname cvn@gs.presence|aware|P3|fp\endcsname{4}
\expandafter\def\csname cvd@gs.presence|aware|P3|fp\endcsname{5{,}559}
\expandafter\def\csname cv@gs.presence|aware|P3|tpr\endcsname{0.247}
\expandafter\def\csname cvn@gs.presence|aware|P3|tpr\endcsname{74}
\expandafter\def\csname cvd@gs.presence|aware|P3|tpr\endcsname{300}
\expandafter\def\csname cv@gs.presence|aware|P4a+A|fp\endcsname{2}
\expandafter\def\csname cvn@gs.presence|aware|P4a+A|fp\endcsname{2}
\expandafter\def\csname cvd@gs.presence|aware|P4a+A|fp\endcsname{5{,}559}
\expandafter\def\csname cv@gs.presence|aware|P4a+A|tpr\endcsname{0.0033}
\expandafter\def\csname cvn@gs.presence|aware|P4a+A|tpr\endcsname{1}
\expandafter\def\csname cvd@gs.presence|aware|P4a+A|tpr\endcsname{300}
\expandafter\def\csname cv@gs.presence|aware|P4a|fp\endcsname{3}
\expandafter\def\csname cvn@gs.presence|aware|P4a|fp\endcsname{3}
\expandafter\def\csname cvd@gs.presence|aware|P4a|fp\endcsname{5{,}559}
\expandafter\def\csname cv@gs.presence|aware|P4a|tpr\endcsname{0.0033}
\expandafter\def\csname cvn@gs.presence|aware|P4a|tpr\endcsname{1}
\expandafter\def\csname cvd@gs.presence|aware|P4a|tpr\endcsname{300}
\expandafter\def\csname cv@gs.presence|aware|no_NI_setting\endcsname{False}
\expandafter\def\csname cv@gs.presence|aware|passes\endcsname{False}
\expandafter\def\csname cv@gs.presence|aware|setting\endcsname{tolerance_db 9}
\expandafter\def\csname cv@gs.presence|perth|P1+A|fp\endcsname{1}
\expandafter\def\csname cvn@gs.presence|perth|P1+A|fp\endcsname{1}
\expandafter\def\csname cvd@gs.presence|perth|P1+A|fp\endcsname{5{,}559}
\expandafter\def\csname cv@gs.presence|perth|P1+A|tpr\endcsname{0.833}
\expandafter\def\csname cvn@gs.presence|perth|P1+A|tpr\endcsname{250}
\expandafter\def\csname cvd@gs.presence|perth|P1+A|tpr\endcsname{300}
\expandafter\def\csname cv@gs.presence|perth|P1|fp\endcsname{0}
\expandafter\def\csname cvn@gs.presence|perth|P1|fp\endcsname{0}
\expandafter\def\csname cvd@gs.presence|perth|P1|fp\endcsname{5{,}559}
\expandafter\def\csname cv@gs.presence|perth|P1|tpr\endcsname{0.843}
\expandafter\def\csname cvn@gs.presence|perth|P1|tpr\endcsname{253}
\expandafter\def\csname cvd@gs.presence|perth|P1|tpr\endcsname{300}
\expandafter\def\csname cv@gs.presence|perth|P2+A|fp\endcsname{4}
\expandafter\def\csname cvn@gs.presence|perth|P2+A|fp\endcsname{4}
\expandafter\def\csname cvd@gs.presence|perth|P2+A|fp\endcsname{5{,}559}
\expandafter\def\csname cv@gs.presence|perth|P2+A|tpr\endcsname{0.777}
\expandafter\def\csname cvn@gs.presence|perth|P2+A|tpr\endcsname{233}
\expandafter\def\csname cvd@gs.presence|perth|P2+A|tpr\endcsname{300}
\expandafter\def\csname cv@gs.presence|perth|P2|fp\endcsname{7}
\expandafter\def\csname cvn@gs.presence|perth|P2|fp\endcsname{7}
\expandafter\def\csname cvd@gs.presence|perth|P2|fp\endcsname{5{,}559}
\expandafter\def\csname cv@gs.presence|perth|P2|tpr\endcsname{0.9}
\expandafter\def\csname cvn@gs.presence|perth|P2|tpr\endcsname{270}
\expandafter\def\csname cvd@gs.presence|perth|P2|tpr\endcsname{300}
\expandafter\def\csname cv@gs.presence|perth|P3+A|fp\endcsname{1}
\expandafter\def\csname cvn@gs.presence|perth|P3+A|fp\endcsname{1}
\expandafter\def\csname cvd@gs.presence|perth|P3+A|fp\endcsname{5{,}559}
\expandafter\def\csname cv@gs.presence|perth|P3+A|tpr\endcsname{0.543}
\expandafter\def\csname cvn@gs.presence|perth|P3+A|tpr\endcsname{163}
\expandafter\def\csname cvd@gs.presence|perth|P3+A|tpr\endcsname{300}
\expandafter\def\csname cv@gs.presence|perth|P3|fp\endcsname{5}
\expandafter\def\csname cvn@gs.presence|perth|P3|fp\endcsname{5}
\expandafter\def\csname cvd@gs.presence|perth|P3|fp\endcsname{5{,}559}
\expandafter\def\csname cv@gs.presence|perth|P3|tpr\endcsname{0.75}
\expandafter\def\csname cvn@gs.presence|perth|P3|tpr\endcsname{225}
\expandafter\def\csname cvd@gs.presence|perth|P3|tpr\endcsname{300}
\expandafter\def\csname cv@gs.presence|perth|P4a+A|fp\endcsname{2}
\expandafter\def\csname cvn@gs.presence|perth|P4a+A|fp\endcsname{2}
\expandafter\def\csname cvd@gs.presence|perth|P4a+A|fp\endcsname{5{,}559}
\expandafter\def\csname cv@gs.presence|perth|P4a+A|tpr\endcsname{0.207}
\expandafter\def\csname cvn@gs.presence|perth|P4a+A|tpr\endcsname{62}
\expandafter\def\csname cvd@gs.presence|perth|P4a+A|tpr\endcsname{300}
\expandafter\def\csname cv@gs.presence|perth|P4a|fp\endcsname{0}
\expandafter\def\csname cvn@gs.presence|perth|P4a|fp\endcsname{0}
\expandafter\def\csname cvd@gs.presence|perth|P4a|fp\endcsname{5{,}559}
\expandafter\def\csname cv@gs.presence|perth|P4a|tpr\endcsname{0.413}
\expandafter\def\csname cvn@gs.presence|perth|P4a|tpr\endcsname{124}
\expandafter\def\csname cvd@gs.presence|perth|P4a|tpr\endcsname{300}
\expandafter\def\csname cv@gs.presence|perth|no_NI_setting\endcsname{False}
\expandafter\def\csname cv@gs.presence|perth|passes\endcsname{False}
\expandafter\def\csname cv@gs.presence|perth|setting\endcsname{default}
\expandafter\def\csname cv@lag.lag|C0+A|modal_ms\endcsname{6}
\expandafter\def\csname cv@lag.lag|C0+A|modal_samples\endcsname{96}
\expandafter\def\csname cvn@lag.lag|C0+A|modal_samples\endcsname{50}
\expandafter\def\csname cvd@lag.lag|C0+A|modal_samples\endcsname{50}
\expandafter\def\csname cv@lag.lag|C0|modal_ms\endcsname{0}
\expandafter\def\csname cv@lag.lag|C0|modal_samples\endcsname{0}
\expandafter\def\csname cvn@lag.lag|C0|modal_samples\endcsname{50}
\expandafter\def\csname cvd@lag.lag|C0|modal_samples\endcsname{50}
\expandafter\def\csname cv@lag.lag|C1a|modal_ms\endcsname{0}
\expandafter\def\csname cv@lag.lag|C1a|modal_samples\endcsname{0}
\expandafter\def\csname cvn@lag.lag|C1a|modal_samples\endcsname{50}
\expandafter\def\csname cvd@lag.lag|C1a|modal_samples\endcsname{50}
\expandafter\def\csname cv@lag.lag|C1b+A|modal_ms\endcsname{6}
\expandafter\def\csname cv@lag.lag|C1b+A|modal_samples\endcsname{96}
\expandafter\def\csname cvn@lag.lag|C1b+A|modal_samples\endcsname{50}
\expandafter\def\csname cvd@lag.lag|C1b+A|modal_samples\endcsname{50}
\expandafter\def\csname cv@lag.lag|C1b|modal_ms\endcsname{0}
\expandafter\def\csname cv@lag.lag|C1b|modal_samples\endcsname{0}
\expandafter\def\csname cvn@lag.lag|C1b|modal_samples\endcsname{50}
\expandafter\def\csname cvd@lag.lag|C1b|modal_samples\endcsname{50}
\expandafter\def\csname cv@lag.lag|O16|modal_ms\endcsname{6.5}
\expandafter\def\csname cv@lag.lag|O16|modal_samples\endcsname{104}
\expandafter\def\csname cvn@lag.lag|O16|modal_samples\endcsname{36}
\expandafter\def\csname cvd@lag.lag|O16|modal_samples\endcsname{50}
\expandafter\def\csname cv@lag.lag|P1+A|modal_ms\endcsname{11.9}
\expandafter\def\csname cv@lag.lag|P1+A|modal_samples\endcsname{191}
\expandafter\def\csname cvn@lag.lag|P1+A|modal_samples\endcsname{31}
\expandafter\def\csname cvd@lag.lag|P1+A|modal_samples\endcsname{50}
\expandafter\def\csname cv@lag.lag|P1|modal_ms\endcsname{5.9}
\expandafter\def\csname cv@lag.lag|P1|modal_samples\endcsname{95}
\expandafter\def\csname cvn@lag.lag|P1|modal_samples\endcsname{32}
\expandafter\def\csname cvd@lag.lag|P1|modal_samples\endcsname{50}
\expandafter\def\csname cv@lag.lag|P2+A|modal_ms\endcsname{6}
\expandafter\def\csname cv@lag.lag|P2+A|modal_samples\endcsname{96}
\expandafter\def\csname cvn@lag.lag|P2+A|modal_samples\endcsname{46}
\expandafter\def\csname cvd@lag.lag|P2+A|modal_samples\endcsname{50}
\expandafter\def\csname cv@lag.lag|P2|modal_ms\endcsname{0}
\expandafter\def\csname cv@lag.lag|P2|modal_samples\endcsname{0}
\expandafter\def\csname cvn@lag.lag|P2|modal_samples\endcsname{45}
\expandafter\def\csname cvd@lag.lag|P2|modal_samples\endcsname{50}
\expandafter\def\csname cv@lag.lag|P3+A|modal_ms\endcsname{10.9}
\expandafter\def\csname cv@lag.lag|P3+A|modal_samples\endcsname{175}
\expandafter\def\csname cvn@lag.lag|P3+A|modal_samples\endcsname{19}
\expandafter\def\csname cvd@lag.lag|P3+A|modal_samples\endcsname{50}
\expandafter\def\csname cv@lag.lag|P3|modal_ms\endcsname{4.9}
\expandafter\def\csname cv@lag.lag|P3|modal_samples\endcsname{79}
\expandafter\def\csname cvn@lag.lag|P3|modal_samples\endcsname{20}
\expandafter\def\csname cvd@lag.lag|P3|modal_samples\endcsname{50}
\expandafter\def\csname cv@lag.lag|P4a+A|modal_ms\endcsname{15.9}
\expandafter\def\csname cv@lag.lag|P4a+A|modal_samples\endcsname{255}
\expandafter\def\csname cvn@lag.lag|P4a+A|modal_samples\endcsname{13}
\expandafter\def\csname cvd@lag.lag|P4a+A|modal_samples\endcsname{50}
\expandafter\def\csname cv@lag.lag|P4a|modal_ms\endcsname{9.9}
\expandafter\def\csname cv@lag.lag|P4a|modal_samples\endcsname{159}
\expandafter\def\csname cvn@lag.lag|P4a|modal_samples\endcsname{12}
\expandafter\def\csname cvd@lag.lag|P4a|modal_samples\endcsname{50}
\expandafter\def\csname cv@lag.lag|P5|modal_ms\endcsname{6.5}
\expandafter\def\csname cv@lag.lag|P5|modal_samples\endcsname{104}
\expandafter\def\csname cvn@lag.lag|P5|modal_samples\endcsname{36}
\expandafter\def\csname cvd@lag.lag|P5|modal_samples\endcsname{50}
\expandafter\def\csname cv@lag.lag|R-NT|modal_ms\endcsname{12.5}
\expandafter\def\csname cv@lag.lag|R-NT|modal_samples\endcsname{200}
\expandafter\def\csname cvn@lag.lag|R-NT|modal_samples\endcsname{38}
\expandafter\def\csname cvd@lag.lag|R-NT|modal_samples\endcsname{50}
\expandafter\def\csname cv@led.collision.files_restored\endcsname{35}
\expandafter\def\csname cvn@led.collision.files_restored\endcsname{35}
\expandafter\def\csname cvd@led.collision.files_restored\endcsname{35}
\expandafter\def\csname cv@led.g1addendum.added\endcsname{182}
\expandafter\def\csname cv@led.g1addendum.changed\endcsname{0}
\expandafter\def\csname cvn@led.g1addendum.changed\endcsname{0}
\expandafter\def\csname cvd@led.g1addendum.changed\endcsname{882}
\expandafter\def\csname cv@led.g4.negative_both\endcsname{True}
\expandafter\def\csname cv@led.g4.verdict_amend2\endcsname{negative (B2 TPR < 0.90 on a held-out family)}
\expandafter\def\csname cv@led.g4.verdict_amend4\endcsname{negative (B2 TPR < 0.90 on a held-out family)}
\expandafter\def\csname cv@led.pd.asv_speakers\endcsname{67}
\expandafter\def\csname cv@led.pd.n_calib_spoof\endcsname{780}
\expandafter\def\csname cv@meta.freeze|amend1|sha8\endcsname{de692e43}
\expandafter\def\csname cv@meta.freeze|amend1|time_et\endcsname{Nov 19, 10:51 a.m. ET}
\expandafter\def\csname cv@meta.freeze|amend2|sha8\endcsname{6c1b6355}
\expandafter\def\csname cv@meta.freeze|amend2|time_et\endcsname{Nov 19, 8:01 p.m. ET}
\expandafter\def\csname cv@meta.freeze|amend3|sha8\endcsname{7d69e3fb}
\expandafter\def\csname cv@meta.freeze|amend3|time_et\endcsname{Nov 20, 7:01 a.m. ET}
\expandafter\def\csname cv@meta.freeze|amend4|sha8\endcsname{116ff7c3}
\expandafter\def\csname cv@meta.freeze|amend4|time_et\endcsname{Nov 20, 8:26 a.m. ET}
\expandafter\def\csname cv@meta.freeze|ext1|sha8\endcsname{bc9a868f}
\expandafter\def\csname cv@meta.freeze|ext1|time_et\endcsname{Nov 22, 8:09 p.m. ET}
\expandafter\def\csname cv@meta.freeze|prereg|sha8\endcsname{7302ecc9}
\expandafter\def\csname cv@meta.freeze|prereg|time_et\endcsname{Nov 19, 8:11 a.m. ET}
\expandafter\def\csname cv@misc.gpu.baseline.audioseal_base|G1.TPR_calibrated|P1|calibration\endcsname{0.313}
\expandafter\def\csname cvn@misc.gpu.baseline.audioseal_base|G1.TPR_calibrated|P1|calibration\endcsname{94}
\expandafter\def\csname cvd@misc.gpu.baseline.audioseal_base|G1.TPR_calibrated|P1|calibration\endcsname{300}
\expandafter\def\csname cv@misc.gpu.baseline.audioseal_base|G1.TPR_calibrated|P2|calibration\endcsname{0.993}
\expandafter\def\csname cvn@misc.gpu.baseline.audioseal_base|G1.TPR_calibrated|P2|calibration\endcsname{298}
\expandafter\def\csname cvd@misc.gpu.baseline.audioseal_base|G1.TPR_calibrated|P2|calibration\endcsname{300}
\expandafter\def\csname cv@misc.gpu.baseline.audioseal_base|G1.TPR_calibrated|P3|calibration\endcsname{0.427}
\expandafter\def\csname cvn@misc.gpu.baseline.audioseal_base|G1.TPR_calibrated|P3|calibration\endcsname{128}
\expandafter\def\csname cvd@misc.gpu.baseline.audioseal_base|G1.TPR_calibrated|P3|calibration\endcsname{300}
\expandafter\def\csname cv@misc.gpu.baseline.audioseal_base|G1.TPR_calibrated|P4a|calibration\endcsname{0.0367}
\expandafter\def\csname cvn@misc.gpu.baseline.audioseal_base|G1.TPR_calibrated|P4a|calibration\endcsname{11}
\expandafter\def\csname cvd@misc.gpu.baseline.audioseal_base|G1.TPR_calibrated|P4a|calibration\endcsname{300}
\expandafter\def\csname cv@misc.gpu.baseline.aware_tol9|B1.TPR_calibrated|P1|calibration\endcsname{0.363}
\expandafter\def\csname cvn@misc.gpu.baseline.aware_tol9|B1.TPR_calibrated|P1|calibration\endcsname{109}
\expandafter\def\csname cvd@misc.gpu.baseline.aware_tol9|B1.TPR_calibrated|P1|calibration\endcsname{300}
\expandafter\def\csname cv@misc.gpu.baseline.aware_tol9|B1.TPR_calibrated|P2|calibration\endcsname{0.223}
\expandafter\def\csname cvn@misc.gpu.baseline.aware_tol9|B1.TPR_calibrated|P2|calibration\endcsname{67}
\expandafter\def\csname cvd@misc.gpu.baseline.aware_tol9|B1.TPR_calibrated|P2|calibration\endcsname{300}
\expandafter\def\csname cv@misc.gpu.baseline.aware_tol9|B1.TPR_calibrated|P3|calibration\endcsname{0.22}
\expandafter\def\csname cvn@misc.gpu.baseline.aware_tol9|B1.TPR_calibrated|P3|calibration\endcsname{66}
\expandafter\def\csname cvd@misc.gpu.baseline.aware_tol9|B1.TPR_calibrated|P3|calibration\endcsname{300}
\expandafter\def\csname cv@misc.gpu.baseline.aware_tol9|B1.TPR_calibrated|P4a|calibration\endcsname{0.0233}
\expandafter\def\csname cvn@misc.gpu.baseline.aware_tol9|B1.TPR_calibrated|P4a|calibration\endcsname{7}
\expandafter\def\csname cvd@misc.gpu.baseline.aware_tol9|B1.TPR_calibrated|P4a|calibration\endcsname{300}
\expandafter\def\csname cv@misc.gpu.baseline.perth|B1.TPR_calibrated|P1|calibration\endcsname{0.877}
\expandafter\def\csname cvn@misc.gpu.baseline.perth|B1.TPR_calibrated|P1|calibration\endcsname{263}
\expandafter\def\csname cvd@misc.gpu.baseline.perth|B1.TPR_calibrated|P1|calibration\endcsname{300}
\expandafter\def\csname cv@misc.gpu.baseline.perth|B1.TPR_calibrated|P2|calibration\endcsname{0.883}
\expandafter\def\csname cvn@misc.gpu.baseline.perth|B1.TPR_calibrated|P2|calibration\endcsname{265}
\expandafter\def\csname cvd@misc.gpu.baseline.perth|B1.TPR_calibrated|P2|calibration\endcsname{300}
\expandafter\def\csname cv@misc.gpu.baseline.perth|B1.TPR_calibrated|P3|calibration\endcsname{0.777}
\expandafter\def\csname cvn@misc.gpu.baseline.perth|B1.TPR_calibrated|P3|calibration\endcsname{233}
\expandafter\def\csname cvd@misc.gpu.baseline.perth|B1.TPR_calibrated|P3|calibration\endcsname{300}
\expandafter\def\csname cv@misc.gpu.baseline.perth|B1.TPR_calibrated|P4a|calibration\endcsname{0.453}
\expandafter\def\csname cvn@misc.gpu.baseline.perth|B1.TPR_calibrated|P4a|calibration\endcsname{136}
\expandafter\def\csname cvd@misc.gpu.baseline.perth|B1.TPR_calibrated|P4a|calibration\endcsname{300}
\expandafter\def\csname cv@misc.gpu.ft.TPR_calibrated|P1|calibration\endcsname{0.57}
\expandafter\def\csname cvn@misc.gpu.ft.TPR_calibrated|P1|calibration\endcsname{171}
\expandafter\def\csname cvd@misc.gpu.ft.TPR_calibrated|P1|calibration\endcsname{300}
\expandafter\def\csname cv@misc.gpu.ft.TPR_calibrated|P2|calibration\endcsname{0.247}
\expandafter\def\csname cvn@misc.gpu.ft.TPR_calibrated|P2|calibration\endcsname{74}
\expandafter\def\csname cvd@misc.gpu.ft.TPR_calibrated|P2|calibration\endcsname{300}
\expandafter\def\csname cv@misc.gpu.ft.TPR_calibrated|P3|calibration\endcsname{0.54}
\expandafter\def\csname cvn@misc.gpu.ft.TPR_calibrated|P3|calibration\endcsname{162}
\expandafter\def\csname cvd@misc.gpu.ft.TPR_calibrated|P3|calibration\endcsname{300}
\expandafter\def\csname cv@misc.gpu.ft.TPR_calibrated|P4a|calibration\endcsname{0.433}
\expandafter\def\csname cvn@misc.gpu.ft.TPR_calibrated|P4a|calibration\endcsname{130}
\expandafter\def\csname cvd@misc.gpu.ft.TPR_calibrated|P4a|calibration\endcsname{300}
\expandafter\def\csname cv@misc.gpu.ft.step_s\endcsname{1.09}
\expandafter\def\csname cv@misc.gpu.ft.visqol_lb\endcsname{-0.218}
\expandafter\def\csname cvd@misc.gpu.ft.visqol_lb\endcsname{300}
\expandafter\def\csname cv@misc.gpu.ft.visqol_median_diff\endcsname{-0.185}
\expandafter\def\csname cvd@misc.gpu.ft.visqol_median_diff\endcsname{300}
\expandafter\def\csname cv@misc.gpu.hours_total\endcsname{1.72}
\expandafter\def\csname cv@misc.probe.shift.audioseal_base.k0.mean_p\endcsname{1}
\expandafter\def\csname cvd@misc.probe.shift.audioseal_base.k0.mean_p\endcsname{3}
\expandafter\def\csname cv@misc.probe.shift.audioseal_base.k128.mean_p\endcsname{0.37}
\expandafter\def\csname cvd@misc.probe.shift.audioseal_base.k128.mean_p\endcsname{3}
\expandafter\def\csname cv@misc.probe.shift.audioseal_base.k152.mean_p\endcsname{0.249}
\expandafter\def\csname cvd@misc.probe.shift.audioseal_base.k152.mean_p\endcsname{3}
\expandafter\def\csname cv@misc.probe.shift.audioseal_base.k320.mean_p\endcsname{0.999}
\expandafter\def\csname cvd@misc.probe.shift.audioseal_base.k320.mean_p\endcsname{3}
\expandafter\def\csname cv@misc.probe.shift.audioseal_base.k64.mean_p\endcsname{0.236}
\expandafter\def\csname cvd@misc.probe.shift.audioseal_base.k64.mean_p\endcsname{3}
\expandafter\def\csname cv@pagg.perth_agg|C0|neg_prereg\endcsname{145}
\expandafter\def\csname cvn@pagg.perth_agg|C0|neg_prereg\endcsname{145}
\expandafter\def\csname cvd@pagg.perth_agg|C0|neg_prereg\endcsname{5{,}559}
\expandafter\def\csname cv@pagg.perth_agg|C0|neg_unrounded\endcsname{145}
\expandafter\def\csname cvn@pagg.perth_agg|C0|neg_unrounded\endcsname{145}
\expandafter\def\csname cvd@pagg.perth_agg|C0|neg_unrounded\endcsname{5{,}559}
\expandafter\def\csname cv@pagg.perth_agg|C0|pos_prereg\endcsname{0.997}
\expandafter\def\csname cvn@pagg.perth_agg|C0|pos_prereg\endcsname{299}
\expandafter\def\csname cvd@pagg.perth_agg|C0|pos_prereg\endcsname{300}
\expandafter\def\csname cv@pagg.perth_agg|C0|pos_unrounded\endcsname{0.997}
\expandafter\def\csname cvn@pagg.perth_agg|C0|pos_unrounded\endcsname{299}
\expandafter\def\csname cvd@pagg.perth_agg|C0|pos_unrounded\endcsname{300}
\expandafter\def\csname cv@pagg.perth_agg|P1|neg_prereg\endcsname{13}
\expandafter\def\csname cvn@pagg.perth_agg|P1|neg_prereg\endcsname{13}
\expandafter\def\csname cvd@pagg.perth_agg|P1|neg_prereg\endcsname{5{,}559}
\expandafter\def\csname cv@pagg.perth_agg|P1|neg_unrounded\endcsname{13}
\expandafter\def\csname cvn@pagg.perth_agg|P1|neg_unrounded\endcsname{13}
\expandafter\def\csname cvd@pagg.perth_agg|P1|neg_unrounded\endcsname{5{,}559}
\expandafter\def\csname cv@pagg.perth_agg|P1|pos_prereg\endcsname{0.953}
\expandafter\def\csname cvn@pagg.perth_agg|P1|pos_prereg\endcsname{286}
\expandafter\def\csname cvd@pagg.perth_agg|P1|pos_prereg\endcsname{300}
\expandafter\def\csname cv@pagg.perth_agg|P1|pos_unrounded\endcsname{0.953}
\expandafter\def\csname cvn@pagg.perth_agg|P1|pos_unrounded\endcsname{286}
\expandafter\def\csname cvd@pagg.perth_agg|P1|pos_unrounded\endcsname{300}
\expandafter\def\csname cv@pagg.perth_agg|P2|neg_prereg\endcsname{10}
\expandafter\def\csname cvn@pagg.perth_agg|P2|neg_prereg\endcsname{10}
\expandafter\def\csname cvd@pagg.perth_agg|P2|neg_prereg\endcsname{5{,}559}
\expandafter\def\csname cv@pagg.perth_agg|P2|neg_unrounded\endcsname{10}
\expandafter\def\csname cvn@pagg.perth_agg|P2|neg_unrounded\endcsname{10}
\expandafter\def\csname cvd@pagg.perth_agg|P2|neg_unrounded\endcsname{5{,}559}
\expandafter\def\csname cv@pagg.perth_agg|P2|pos_prereg\endcsname{0.923}
\expandafter\def\csname cvn@pagg.perth_agg|P2|pos_prereg\endcsname{277}
\expandafter\def\csname cvd@pagg.perth_agg|P2|pos_prereg\endcsname{300}
\expandafter\def\csname cv@pagg.perth_agg|P2|pos_unrounded\endcsname{0.923}
\expandafter\def\csname cvn@pagg.perth_agg|P2|pos_unrounded\endcsname{277}
\expandafter\def\csname cvd@pagg.perth_agg|P2|pos_unrounded\endcsname{300}
\expandafter\def\csname cv@pagg.perth_agg|P3|neg_prereg\endcsname{12}
\expandafter\def\csname cvn@pagg.perth_agg|P3|neg_prereg\endcsname{12}
\expandafter\def\csname cvd@pagg.perth_agg|P3|neg_prereg\endcsname{5{,}559}
\expandafter\def\csname cv@pagg.perth_agg|P3|neg_unrounded\endcsname{12}
\expandafter\def\csname cvn@pagg.perth_agg|P3|neg_unrounded\endcsname{12}
\expandafter\def\csname cvd@pagg.perth_agg|P3|neg_unrounded\endcsname{5{,}559}
\expandafter\def\csname cv@pagg.perth_agg|P3|pos_prereg\endcsname{0.833}
\expandafter\def\csname cvn@pagg.perth_agg|P3|pos_prereg\endcsname{250}
\expandafter\def\csname cvd@pagg.perth_agg|P3|pos_prereg\endcsname{300}
\expandafter\def\csname cv@pagg.perth_agg|P3|pos_unrounded\endcsname{0.833}
\expandafter\def\csname cvn@pagg.perth_agg|P3|pos_unrounded\endcsname{250}
\expandafter\def\csname cvd@pagg.perth_agg|P3|pos_unrounded\endcsname{300}
\expandafter\def\csname cv@pagg.perth_agg|P4a|neg_prereg\endcsname{0}
\expandafter\def\csname cvn@pagg.perth_agg|P4a|neg_prereg\endcsname{0}
\expandafter\def\csname cvd@pagg.perth_agg|P4a|neg_prereg\endcsname{5{,}559}
\expandafter\def\csname cv@pagg.perth_agg|P4a|neg_unrounded\endcsname{0}
\expandafter\def\csname cvn@pagg.perth_agg|P4a|neg_unrounded\endcsname{0}
\expandafter\def\csname cvd@pagg.perth_agg|P4a|neg_unrounded\endcsname{5{,}559}
\expandafter\def\csname cv@pagg.perth_agg|P4a|pos_prereg\endcsname{0.37}
\expandafter\def\csname cvn@pagg.perth_agg|P4a|pos_prereg\endcsname{111}
\expandafter\def\csname cvd@pagg.perth_agg|P4a|pos_prereg\endcsname{300}
\expandafter\def\csname cv@pagg.perth_agg|P4a|pos_unrounded\endcsname{0.37}
\expandafter\def\csname cvn@pagg.perth_agg|P4a|pos_unrounded\endcsname{111}
\expandafter\def\csname cvd@pagg.perth_agg|P4a|pos_unrounded\endcsname{300}

\newcommand{\cv}[1]{\ifcsname cv@#1\endcsname\csname cv@#1\endcsname\else\errmessage{Unbound claim: #1}\fi}
\newcommand{\cvn}[1]{\ifcsname cvn@#1\endcsname\csname cvn@#1\endcsname\else\errmessage{Unbound numerator: #1}\fi}
\newcommand{\cvd}[1]{\ifcsname cvd@#1\endcsname\csname cvd@#1\endcsname\else\errmessage{Unbound denominator: #1}\fi}
\newcommand{\cvlo}[1]{\ifcsname cvlo@#1\endcsname\csname cvlo@#1\endcsname\else\errmessage{Unbound CI low: #1}\fi}
\newcommand{\cvhi}[1]{\ifcsname cvhi@#1\endcsname\csname cvhi@#1\endcsname\else\errmessage{Unbound CI high: #1}\fi}
\newif\ifFiveTTS
\FiveTTStrue

\newcommand{\todo}[1]{}
\begin{document}
\date{}
\title{Can a Callee Still Detect an AI Caller's Watermark? Speech Watermarks Through Telephony Codecs}
\hypersetup{pdftitle={Can a Callee Still Detect an AI Caller's Watermark? Speech Watermarks Through Telephony Codecs},pdfauthor={Xuechun Luo, Ray Zhang, Haoyu Zhou, Chenchen Ma, Weicheng Wang}}
\author{\begin{tabular}{@{}c@{}}
\begin{tabular}[t]{@{}c@{}}\normalsize Xuechun Luo\\[-1pt]\footnotesize\href{mailto:lexiluo@meta.com}{\texttt{lexiluo@meta.com}}\end{tabular}\hspace{1.6em}\begin{tabular}[t]{@{}c@{}}\normalsize Ray Zhang\\[-1pt]\footnotesize\href{mailto:rayz1@meta.com}{\texttt{rayz1@meta.com}}\end{tabular}\hspace{1.6em}\begin{tabular}[t]{@{}c@{}}\normalsize Haoyu Zhou\\[-1pt]\footnotesize\href{mailto:haoyuzhou@meta.com}{\texttt{haoyuzhou@meta.com}}\end{tabular}\\[6pt]
\begin{tabular}[t]{@{}c@{}}\normalsize Chenchen Ma\\[-1pt]\footnotesize\href{mailto:chenchenma0131@meta.com}{\texttt{chenchenma0131@meta.com}}\end{tabular}\hspace{1.6em}\begin{tabular}[t]{@{}c@{}}\normalsize Weicheng Wang\textsuperscript{*}\\[-1pt]\footnotesize\href{mailto:weichengw95@meta.com}{\texttt{weichengw95@meta.com}}\end{tabular}\\[4pt]
{\footnotesize \textsuperscript{*}Corresponding author}
\end{tabular}}
\maketitle
\begin{abstract}
AI voice agents now place ordinary phone calls, and regulators want AI callers to be identifiable.
Vendors embed inaudible watermarks in agent speech, so a callee could check for the provider's mark.
Phone calls, however, rebuild the voice from a compact codec model, sometimes more than once.
In this paper, we ask whether a callee can still detect such a mark.
We build an offline channel suite from reference codecs checked against official test vectors and measure released watermarks under negligent, stripping and forging operators.
Much of what looks like codec damage is a verifier problem: codec delay desynchronizes detectors, and clean-audio thresholds reject surviving marks.
The tandem path through the landline codec, by contrast, removes most marks of acceptable quality.
A stripping codec chain leaves only the lowest-quality mark detectable on most utterances.
We also evaluate verifier-side repairs and passive deepfake detectors against pre-registered criteria.
No configuration passes our detection, false-accept and quality budget on every mobile path.
The repairs recover only part of the tandem loss, and passive detectors flag more human speech after the codecs.
\end{abstract}

\section{Introduction}
\label{sec:intro}
AI voice agents now place and answer ordinary phone calls.
They reach the telephone network through SIP trunks and media streams~\cite{openairtsip,elsip,retelltel,vapisip}, so what they send and receive is narrowband or wideband telephone speech.
ElevenLabs, for example, states that its SIP deployment sends and receives G.711 at 8\,kHz or G.722 at 16\,kHz~\cite{elsip}, and Twilio media streams always carry 8\,kHz $\mu$-law audio~\cite{twiliomedia}.
Picture an agent of provider P that calls a bank's customer line, where a screening agent picks up first.
Before it acts on the call, the screening agent wants to know whether the caller is P's agent, a human, or something else.

Regulators and vendors have started to ask for exactly this.
The FCC has proposed rules that would require callers to disclose when a call is AI-generated~\cite{fcc2484}, after ruling that AI-generated voices are artificial under the TCPA~\cite{fcc2417}.
The EU AI Act requires providers to mark synthetic audio in a machine-readable way, and the Commission's guidelines ask AI agents to disclose their artificial nature~\cite{euaiaart50,ecart50guide}.
One contact-center vendor states that every utterance of its phone agent carries an inaudible watermark, and it also warns that compression and transcoding may prevent a later detection~\cite{dixa}.
Resemble AI states that its Perth watermark survives telephony compression and transcoding~\cite{resembletelnyx,chatterboxv3}.
Spoken disclosure is not a reliable substitute.
In a recent measurement of unwanted calls, almost none of the calls whose opening a detector labeled synthetic disclosed automation, and the same detector sometimes reached opposite verdicts on the same recording played on two calls~\cite{arxiv260911137}.
Meanwhile, AI agents increasingly call other AI agents~\cite{arxiv261118050}, and voice agents can carry out common scams~\cite{arxiv241015650} and simulate scam calls~\cite{arxiv250806457}.

Existing work tests speech watermarks against MP3, Opus and neural codecs~\cite{arxiv261104716,arxiv250614398,arxiv261004151}.
One benchmark replays a VoIP path with speech enhancement and Opus~\cite{doi101109access20263685903}, and one new mark is trained for telephone channels and tested over a 4G telephone channel~\cite{doi101117123120033}.
None of these evaluates released provenance marks on cellular and tandem paths built from codecs checked against the standards' test vectors.
They also do not compare the marks under a common quality, detection and false-accept budget.
A caller-authentication system designs a new real-time mark and assumes that cellular codecs preserve the content it uses~\cite{arxiv260109327}.

In this paper, we ask whether a callee-side verifier can still detect a provider's mark after the call has crossed the telephone network.
Detection is a necessary condition for watermark-based disclosure, not provider authentication, since anyone with a released embedder can mark speech.
We build an offline channel suite from the 3GPP reference implementations of AMR, AMR-WB and EVS, and we checked these three codecs against their official test vectors.
The suite adds ITU-T tools for G.711 and G.722, a G.729 implementation that passes its test campaign, and the Opus reference codec.
We consider three operators of an AI calling agent.
The negligent operator lets its marks meet the network unaided.
The stripping operator chooses codec chains that remove its marks, and the forger wants other speech to pass as a compliant agent's.
We evaluate seven released watermark configurations from six families, along with five released deepfake detectors.
For the watermarks, we also calibrate thresholds on human speech that crossed the same channel.
For the deepfake detectors, we fix thresholds on clean speech and report equal error rates per channel.
We froze a pre-registration before the first measurement and amended it four times, each time before the measurements that the amendment governs.
Section~\ref{sec:discussion} and Appendix~\ref{sec:ledger} list the amendments and both verdicts where a rule changed.

The results are mostly negative.
At their default decision rules, AudioSeal and WavMark miss most marks on the AMR profiles.
Perth and AWARE survive a single cellular codec at the same rules, but they miss most marks after the AMR-NB, G.711 and AMR-NB tandem.
In our pre-registered matched-budget check (Table~\ref{tab:gstop}), no configuration that meets the quality condition reaches ninety percent detection with at most one false accept on all eight mobile profiles.
A codec chain chosen by a stripping operator leaves CRAW, the mark with the lowest quality, detected on \cvn{g2.SO.final.craw.tpr} of \cvd{g2.SO.final.craw.tpr} utterances, and every other mark on at most \cvn{g2.SO.final.timbre.tpr}.
Much of AudioSeal's loss, however, is a verifier problem rather than a lost signal.
Codec delay throws its detector out of step, and a threshold set on clean audio rejects marks that survive.
With offset search and recalibration, we recover most utterances on AMR.
A small learned decoder over the frozen detector raises detection after the tandem, but it falls short of our pre-registered target.
When speech enhancement comes before the tandem, the decoder finds only \cvn{g3.3|b2|seed1|TPR_calibrated|P4a+A|appraisal} and \cvn{g3.3|b2|seed2|TPR_calibrated|P4a+A|appraisal} of \cvd{g3.3|b2|seed1|TPR_calibrated|P4a+A|appraisal} marks with its two seeds.
The same qualitative picture holds when the host is synthetic speech from \cv{e1s.n_hosts_word} open TTS models instead of human speech, although synthetic hosts are markedly harder on some paths (Section~\ref{sec:tts}).
Passive detectors do not fill the gap.
Consistent with recent reports, they miss a newer voice-cloning model, and they flag more human speech after the same codecs.

In summary, we make three contributions.
\begin{itemize}
\item We build a telephone channel suite whose cellular codecs are checked against their conformance vectors.
With it, we measure seven released speech watermark configurations under negligent, stripping and forging operators on cellular and agent call paths (Sections~\ref{sec:background}, \ref{sec:channel}, \ref{sec:defaults} and~\ref{sec:operators}).
\item We separate the causes of the failures.
Much of what looks like codec damage comes from codec delay and from thresholds set on clean audio.
Short payloads limit calibrated payload checks, and the tandem path defeats every verifier we tried (Sections~\ref{sec:mechanism} and~\ref{sec:discussion}).
\item We evaluate verifier-side repairs and passive detectors against pre-registered criteria, and we report the negative results in full (Sections~\ref{sec:defenses} and~\ref{sec:pd}).
\end{itemize}

\section{Background and Threat Model}
\label{sec:background}

\subsection{How a call carries speech}
A phone codec can send a description of the speech instead of the samples themselves.
VoLTE handsets must support AMR-NB~\cite{ts26073} and AMR-WB~\cite{ts26173}, and EVS~\cite{ts26442} when they offer super-wideband calls~\cite{gsmair92}; Opus~\cite{rfc6716} is designed for interactive applications that include Voice over IP.
In AMR, each 20\,ms frame describes the shape of the speech spectrum, its pitch lag and an excitation signal. The decoder uses those parameters to reconstruct speech. A watermark added to the original waveform therefore has to survive reconstruction, not just a reduction in sample rate.
EVS combines linear-predictive and transform coding, and it can switch between its modes on a frame-by-frame basis~\cite{ts26445}.
Older network codecs such as G.711~\cite{ituG711} quantize the waveform itself.
A call may cross a boundary where the two sides use different codecs. If the networks cannot pass the coded speech through, a transcoder decodes it to PCM and encodes it again.
The GSMA profile for voice over LTE requires handsets to support all AMR and AMR-WB modes and requires network entities that offer transcoder-free interworking to support a stated subset of them~\cite{gsmair92}.

\subsection{Speech watermarks}
A post-hoc embedder changes an existing speech waveform to carry a mark. AudioSeal and SilentCipher exemplify learned in-band marking~\cite{arxiv240117264,arxiv240603822}; WavMark, Timbre and CRAW also illustrate how a mark can carry bits~\cite{arxiv230812770,arxiv231203410,arxiv260903107}. A presence detector gives the verifier a score to compare with a threshold. A payload detector returns bits that the verifier can compare with an expected value.
Table~\ref{tab:marks} lists the configurations we evaluate and the task that each default decision rule performs.
By default rule we mean the rule shipped with the mark, except for Perth. Its detector returns frame outputs but no call-audio aggregation rule, so we use the aggregation fixed in our pre-registration.
Running this aggregation on the unrounded instead of the rounded frame outputs gives the same detection counts on C0 and every core profile.
A verifier that knows the expected payload has more information than one that must decide blindly.
Tables at default decision rules therefore use each mark's own task, while the matched-budget check of Section~\ref{sec:defenses} keeps the presence and payload tasks apart.
\begin{table}[t]\centering\small
\caption{Default decision rules for the released configurations. Payload decisions compare recovered and expected bits. AudioSeal and AWARE can also decode bits; the matched-budget check scores that task separately from presence, with a calibrated threshold on bit accuracy. SilentCipher~\cite{arxiv240603822} did not pass the positive control, so it is not in the comparison.}
\label{tab:marks}
\setlength{\tabcolsep}{3pt}
\begin{tabular}{p{0.24\columnwidth}p{0.17\columnwidth}p{0.5\columnwidth}}\toprule
Mark & Task & Default decision rule \\ \midrule
AudioSeal~\cite{arxiv240117264}, base and streaming & presence (also 16-bit payload) & detector probability above one half \\
Perth~\cite{chatterbox} & presence & mean of the rounded per-frame output above one half (our aggregation; no aggregate rule is released) \\
AWARE~\cite{arxiv251017512} & presence (also 20-bit payload) & confidence of at least one half \\
WavMark~\cite{arxiv230812770} & 16-bit payload & decoded payload equals the embedded one \\
Timbre~\cite{arxiv231203410} & 10-bit payload & all ten bits correct \\
CRAW~\cite{arxiv260903107} & 10-bit payload & all ten bits correct after error correction \\
\bottomrule\end{tabular}\end{table}

\subsection{Threat model}
The verifier is on the receiving side: it might be the callee's screening agent, a separate application, or the terminating carrier. It receives audio and looks for a specified mark. It must distinguish marked speech from unmarked human speech at a fixed false-accept budget. We test whether it can do so after the audio crosses a telephone path.
Detection is not provider authentication.
The embedders we study are public. A positive decision is evidence for the mark, not proof of who created the audio or that the audio is fresh. The evaluated configurations do not supply keyed provider authentication and freshness.
Conversely, a missing mark does not show that the caller is human.
We therefore measure a necessary condition for watermark-based disclosure: whether a compliant provider's mark is still detectable when the call arrives.
We consider three operators of an AI calling agent.
A \emph{negligent} operator marks its speech and leaves the mark to cross the channel as-is. A \emph{stripping} operator deliberately applies codec processing before transmission to reduce detection. A \emph{forger} tries to make other speech pass a check for the provider's mark. These are three different tests of the receiver's decision, not tests of caller identity.
We do not consider speech produced by models that never mark their output: a watermark cannot attribute such speech, and our results say nothing about it.
We run no live calls and measure no carrier network; our channels are offline profiles built from standard reference code, which we describe next.

\section{Channel Suite and Qualification}
\label{sec:channel}
\begin{table}[t]\centering\small
\caption{Offline channel profiles. We use 3GPP reference code for cellular codecs, ITU-T tools for G.711 and G.722, bcg729 for G.729, and the Opus reference codec. Audio enters at 16\,kHz. Narrowband routes convert to 8\,kHz and back with the same pinned resampler. A denotes WebRTC speech enhancement before the first encoder: noise suppression and voice activity detection, without gain control.}
\label{tab:profiles}
\setlength{\tabcolsep}{3pt}
\begin{tabular}{lp{0.70\columnwidth}}\toprule
ID & Chain \\ \midrule
C0 & wideband identity (control) \\
C1a & narrowband resampling only (control) \\
C1b & narrowband, G.711 $\mu$-law~\cite{ituG711} (control for P3, P4a) \\
P1 & AMR-WB 12.65\,kb/s~\cite{ts26173} \\
P2 & EVS 13.2\,kb/s wideband~\cite{ts26442} \\
P3 & AMR-NB 12.2\,kb/s~\cite{ts26073} \\
P4a & AMR-NB 12.2\,kb/s, G.711 $\mu$-law, AMR-NB 12.2\,kb/s (transcoding through PCM) \\
P5 & Opus voip, wideband 12\,kb/s~\cite{rfc6716} (reported only) \\
O16 & Opus voip, wideband 16\,kb/s (reported only) \\
$\cdot$+A & the same chain with A applied first \\
R-NT & approximation of the DeepMark VoIP path~\cite{doi101109access20263685903}: A, Opus 16\,kb/s, two percent random packet loss, no delay or jitter \\
\bottomrule\end{tabular}\end{table}

\begin{figure*}[t]\centering
\includegraphics[width=\textwidth]{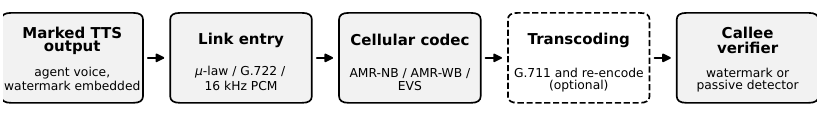}
\caption{Schematic of the path from an AI caller to a callee. Speech may enter the telephone link as $\mu$-law, G.722 or 16\,kHz PCM, may cross a cellular codec, and may be decoded and re-encoded through G.711 when the networks do not negotiate a transcoder-free path. Table~\ref{tab:profiles} lists the chains we evaluate. The core profiles start with 16\,kHz PCM.}
\label{fig:channel}
\end{figure*}
Figure~\ref{fig:channel} shows the call path and Table~\ref{tab:profiles} lists the channel profiles.
P1 through P4a are the core mobile profiles. We use them for the boundary verdict in Section~\ref{sec:defaults}. The matched-budget check adds their four speech-enhancement variants (Section~\ref{sec:defenses}). The controls tell us how much of a loss we observe without the mobile codec.
The core profiles draw on the GSMA list of codecs supported in the VoLTE profile~\cite{gsmair92} and the 3GPP tandem configuration in which speech codecs are not bypassed~\cite{ts28062}.
R-NT borrows the speech enhancement, 16\,kb/s Opus and two percent random packet loss from DeepMark's VoIP path~\cite{doi101109access20263685903}. It omits delay and jitter emulation. We use it for context and do not reproduce DeepMark's metric.

\paragraph{Reference codecs.}
We use the 3GPP fixed-point reference implementations of AMR-NB~\cite{ts26073}, AMR-WB~\cite{ts26173} and EVS~\cite{ts26442}, the ITU-T software tools for G.711 and G.722, the open bcg729 implementation of G.729, and the Opus reference codec~\cite{rfc6716}.
Before the study measurements, we used the official test material to check the three cellular builds.
The AMR-NB build reproduced \cv{g0.conformance_amrnb_26074_speech_with_reference_output} speech vectors of TS 26.074~\cite{ts26074} byte for byte, and the AMR-WB build reproduced \cv{g0.conformance_amrwb_26174_speech_all_modes} of TS 26.174.
The EVS build passed all \cv{g0.conformance_evs_26444_all} encoder and decoder comparisons listed in the readme files of the TS 26.444 test package~\cite{ts26444}, including frame-erasure and jitter-buffer decoding.
The bcg729 build passed its ITU-derived test campaign (encoder \cv{g0.conformance_bcg729_encoder}, decoder \cv{g0.conformance_bcg729_decoder}, comfort-noise decoder \cv{g0.conformance_bcg729_CNGdecoder}).
Our own file drivers for G.711, G.729, AMR and EVS reproduced the outputs of the reference tools in \cv{g0.conformance_driver_checks} checks.
The Opus decoder passed the RFC~8251 test vectors at 16\,kHz and 48\,kHz (\cv{conf.opus_rfc8251_16000} and \cv{conf.opus_rfc8251_48000} checks), and the G.722 tool reproduced its test vectors (\cv{conf.g722_stl_vectors}).

\paragraph{Audio at link boundaries.}
The wrapper exchanges 16-bit PCM at the link rate. It uses the same pinned resampler wherever the rate changes. Before embedding, we set each source to $-26$\,dBov using the active speech level measure~\cite{ituP56}.
With the codec replaced by an identity, the wrapper returned each of the \cvd{g0.appraisal_C0_identity_within_1LSB} appraisal sources within one least significant bit.
Each channel run writes a per-hop log with the hash of every bitstream, every utterance is scored from exactly one stored bitstream per profile, and a repeated run on a fixed subset reproduced the scores byte for byte.

\paragraph{Excluded pilot path.}
The pilot used a statically linked ffmpeg build to encode AMR-NB.
When we encoded the official AMR-NB test input with that build and decoded the result with a conformant decoder, none of its output frames matched the official reference output.
We excluded that path from the study.

\paragraph{Populations.}
We use the LibriSpeech~\cite{doi101109icassp20157178964} development split to choose thresholds and the test split to measure performance. The two splits have disjoint speakers.
Each split has \cv{g0.calibration_positives} marked utterances drawn round-robin over \cv{g0.calibration_positive_speakers} speakers, with seeded payloads, and all utterances of the split serve as unmarked negatives: \cv{g0.calibration_negatives} for calibration and \cv{g0.appraisal_negatives} for appraisal.
We choose calibrated thresholds without the appraisal split. Unless stated otherwise, detection and false-accept rates at fixed operating points come from appraisal speech.
We froze these populations, the profiles, the threshold rules and the pass or fail rules in a pre-registration before the first measurement, and we list its four amendments in Section~\ref{sec:discussion}.

\section{Negligent Operator: Survival at Default Decision Rules}
\label{sec:defaults}
\begin{table}[t]\centering\small
\caption{Default-rule detections on the appraisal split. Each cell counts detections out of \cvd{g1.TPR_default|audioseal_base|P1|appraisal} marked utterances from \cv{g0.appraisal_positive_speakers} speakers. The wideband identity C0 controls for P1 and P2. C1a only resamples; C1b uses G.711 and controls for P3 and P4a.}
\label{tab:defaults}
\setlength{\tabcolsep}{3pt}
\begin{tabular}{lrrrrrrr}\toprule
Mark & C0 & C1a & C1b & P1 & P2 & P3 & P4a \\ \midrule
AudioSeal & \cvn{g1.TPR_default|audioseal_base|C0|appraisal} & \cvn{g1.TPR_default|audioseal_base|C1a|appraisal} & \cvn{g1.TPR_default|audioseal_base|C1b|appraisal} & \cvn{g1.TPR_default|audioseal_base|P1|appraisal} & \cvn{g1.TPR_default|audioseal_base|P2|appraisal} & \cvn{g1.TPR_default|audioseal_base|P3|appraisal} & \cvn{g1.TPR_default|audioseal_base|P4a|appraisal} \\
AudioSeal (str.) & \cvn{g1.TPR_default|audioseal_streaming|C0|appraisal} & \cvn{g1.TPR_default|audioseal_streaming|C1a|appraisal} & \cvn{g1.TPR_default|audioseal_streaming|C1b|appraisal} & \cvn{g1.TPR_default|audioseal_streaming|P1|appraisal} & \cvn{g1.TPR_default|audioseal_streaming|P2|appraisal} & \cvn{g1.TPR_default|audioseal_streaming|P3|appraisal} & \cvn{g1.TPR_default|audioseal_streaming|P4a|appraisal} \\
Perth & \cvn{g1.TPR_default|perth|C0|appraisal} & \cvn{g1.TPR_default|perth|C1a|appraisal} & \cvn{g1.TPR_default|perth|C1b|appraisal} & \cvn{g1.TPR_default|perth|P1|appraisal} & \cvn{g1.TPR_default|perth|P2|appraisal} & \cvn{g1.TPR_default|perth|P3|appraisal} & \cvn{g1.TPR_default|perth|P4a|appraisal} \\
WavMark & \cvn{g1.TPR_default|wavmark|C0|appraisal} & \cvn{g1.TPR_default|wavmark|C1a|appraisal} & \cvn{g1.TPR_default|wavmark|C1b|appraisal} & \cvn{g1.TPR_default|wavmark|P1|appraisal} & \cvn{g1.TPR_default|wavmark|P2|appraisal} & \cvn{g1.TPR_default|wavmark|P3|appraisal} & \cvn{g1.TPR_default|wavmark|P4a|appraisal} \\
Timbre & \cvn{g1.TPR_default|timbre|C0|appraisal} & \cvn{g1.TPR_default|timbre|C1a|appraisal} & \cvn{g1.TPR_default|timbre|C1b|appraisal} & \cvn{g1.TPR_default|timbre|P1|appraisal} & \cvn{g1.TPR_default|timbre|P2|appraisal} & \cvn{g1.TPR_default|timbre|P3|appraisal} & \cvn{g1.TPR_default|timbre|P4a|appraisal} \\
CRAW & \cvn{g1.TPR_default|craw|C0|appraisal} & \cvn{g1.TPR_default|craw|C1a|appraisal} & \cvn{g1.TPR_default|craw|C1b|appraisal} & \cvn{g1.TPR_default|craw|P1|appraisal} & \cvn{g1.TPR_default|craw|P2|appraisal} & \cvn{g1.TPR_default|craw|P3|appraisal} & \cvn{g1.TPR_default|craw|P4a|appraisal} \\
AWARE & \cvn{g1.TPR_default|aware|C0|appraisal} & \cvn{g1.TPR_default|aware|C1a|appraisal} & \cvn{g1.TPR_default|aware|C1b|appraisal} & \cvn{g1.TPR_default|aware|P1|appraisal} & \cvn{g1.TPR_default|aware|P2|appraisal} & \cvn{g1.TPR_default|aware|P3|appraisal} & \cvn{g1.TPR_default|aware|P4a|appraisal} \\
\bottomrule\end{tabular}\end{table}

Table~\ref{tab:defaults} asks what a callee sees when the caller embeds a mark and the verifier leaves the detector at its default rule. In the wideband control, the included detectors find nearly all marked utterances.
High detection does not imply few false accepts. Even without a codec, Perth's default rule accepts \cvn{pagg.perth_agg|C0|neg_prereg} of \cvd{pagg.perth_agg|C0|neg_prereg} human appraisal utterances.
AudioSeal and WavMark miss most marked utterances on the AMR profiles. AudioSeal detects \cvn{g1.TPR_default|audioseal_base|P1|appraisal} after AMR-WB and WavMark \cvn{g1.TPR_default|wavmark|P1|appraisal}, both out of \cvd{g1.TPR_default|wavmark|P1|appraisal}.
Resemble AI says PerTh survives compression and transcoding in its Telnyx integration~\cite{resembletelnyx}. We test the research release, not the integration. At default rules, Perth and AWARE detect most marks after a single cellular codec but miss most after the tandem.
After the AMR-NB, G.711 and AMR-NB chain, Perth detects \cvn{g1.TPR_default|perth|P4a|appraisal} and AWARE \cvn{g1.TPR_default|aware|P4a|appraisal} of \cvd{g1.TPR_default|aware|P4a|appraisal}.
CRAW stays detectable on the core profiles, with \cvn{g1.TPR_default|craw|P4a|appraisal} detections after the tandem.
Timbre's detection count drops even in the narrowband control, with \cvn{g1.TPR_default|timbre|C1a|appraisal} detections after resampling alone (C1a) and \cvn{g1.TPR_default|timbre|C1b|appraisal} after G.711 alone (C1b).
\paragraph{Agent call paths.}
\begin{table}[t]\centering\small
\caption{Default-rule detections on offline paths motivated by documented agent link formats, plus an Opus app control. Each cell counts detections out of \cvd{g2.TPR_default|audioseal_base|AP_ulaw_NB122|appraisal} marked appraisal utterances. AMR-NB runs at 12.2\,kb/s, AMR-WB at 12.65\,kb/s and Opus at 16\,kb/s. AS is AudioSeal and WM is WavMark.}
\label{tab:agentpaths}
\setlength{\tabcolsep}{1.5pt}
\begin{tabular}{@{}lrrrrrrr@{}}\toprule
Path & AS & AS-s & Perth & AWARE & CRAW & Timbre & WM \\ \midrule
$\mu$-law, AMR-NB & \cvn{g2.TPR_default|audioseal_base|AP_ulaw_NB122|appraisal} & \cvn{g2.TPR_default|audioseal_streaming|AP_ulaw_NB122|appraisal} & \cvn{g2.TPR_default|perth|AP_ulaw_NB122|appraisal} & \cvn{g2.TPR_default|aware|AP_ulaw_NB122|appraisal} & \cvn{g2.TPR_default|craw|AP_ulaw_NB122|appraisal} & \cvn{g2.TPR_default|timbre|AP_ulaw_NB122|appraisal} & \cvn{g2.TPR_default|wavmark|AP_ulaw_NB122|appraisal} \\
$\mu$-law, AMR-WB & \cvn{g2.TPR_default|audioseal_base|AP_ulaw_WB1265|appraisal} & \cvn{g2.TPR_default|audioseal_streaming|AP_ulaw_WB1265|appraisal} & \cvn{g2.TPR_default|perth|AP_ulaw_WB1265|appraisal} & \cvn{g2.TPR_default|aware|AP_ulaw_WB1265|appraisal} & \cvn{g2.TPR_default|craw|AP_ulaw_WB1265|appraisal} & \cvn{g2.TPR_default|timbre|AP_ulaw_WB1265|appraisal} & \cvn{g2.TPR_default|wavmark|AP_ulaw_WB1265|appraisal} \\
G.722, AMR-WB & \cvn{g2.TPR_default|audioseal_base|AP_g722_WB1265|appraisal} & \cvn{g2.TPR_default|audioseal_streaming|AP_g722_WB1265|appraisal} & \cvn{g2.TPR_default|perth|AP_g722_WB1265|appraisal} & \cvn{g2.TPR_default|aware|AP_g722_WB1265|appraisal} & \cvn{g2.TPR_default|craw|AP_g722_WB1265|appraisal} & \cvn{g2.TPR_default|timbre|AP_g722_WB1265|appraisal} & \cvn{g2.TPR_default|wavmark|AP_g722_WB1265|appraisal} \\
$\mu$-law, G.729 & \cvn{g2.TPR_default|audioseal_base|AP_ulaw_G729|appraisal} & \cvn{g2.TPR_default|audioseal_streaming|AP_ulaw_G729|appraisal} & \cvn{g2.TPR_default|perth|AP_ulaw_G729|appraisal} & \cvn{g2.TPR_default|aware|AP_ulaw_G729|appraisal} & \cvn{g2.TPR_default|craw|AP_ulaw_G729|appraisal} & \cvn{g2.TPR_default|timbre|AP_ulaw_G729|appraisal} & \cvn{g2.TPR_default|wavmark|AP_ulaw_G729|appraisal} \\
Opus & \cvn{g2.TPR_default|audioseal_base|AP_opus16|appraisal} & \cvn{g2.TPR_default|audioseal_streaming|AP_opus16|appraisal} & \cvn{g2.TPR_default|perth|AP_opus16|appraisal} & \cvn{g2.TPR_default|aware|AP_opus16|appraisal} & \cvn{g2.TPR_default|craw|AP_opus16|appraisal} & \cvn{g2.TPR_default|timbre|AP_opus16|appraisal} & \cvn{g2.TPR_default|wavmark|AP_opus16|appraisal} \\
\bottomrule\end{tabular}\end{table}

A platform can encode the synthesizer's output for the telephone link before it reaches a mobile codec. Table~\ref{tab:agentpaths} combines documented link formats with our offline routes. The resulting chains are not measurements of the platforms or their carriers.
AudioSeal detects \cvn{g2.TPR_default|audioseal_base|AP_ulaw_NB122|appraisal} of \cvd{g2.TPR_default|audioseal_base|AP_ulaw_NB122|appraisal} utterances when $\mu$-law audio enters an AMR-NB call and none when it enters G.729.
AWARE detects few marks after G.729, with \cvn{g2.TPR_default|aware|AP_ulaw_G729|appraisal} detections, while Perth keeps \cvn{g2.TPR_default|perth|AP_ulaw_G729|appraisal}.
The Opus path, which stands for app-to-app calls rather than a documented platform path, is the mildest, but AudioSeal still detects only \cvn{g2.TPR_default|audioseal_base|AP_opus16|appraisal}.

\paragraph{Pre-registered boundaries.}
We use \emph{codec boundary} for a loss that passes the pre-registered rule. The default detector must first find the mark on at least 95\% of clean utterances, with the control within five percentage points of clean.
The control is C0 for P1 and P2, and C1b (G.711 alone) for P3 and P4a.
The profile must also cut detection by at least forty percentage points, with a speaker-cluster bootstrap lower bound of at least twenty-five.
Four of the six families meet this rule.
AudioSeal loses \cv{g1.drop|audioseal_base|P1} percentage points after AMR-WB (95\% interval \cvlo{g1.drop|audioseal_base|P1} to \cvhi{g1.drop|audioseal_base|P1}) and \cv{g1.drop|audioseal_base|P3} after AMR-NB, and WavMark at least \cv{g1.drop|wavmark|P1} on every core profile.
Perth and AWARE meet the boundary rule only on the tandem, losing \cv{g1.drop|perth|P4a} points (95\% interval \cvlo{g1.drop|perth|P4a} to \cvhi{g1.drop|perth|P4a}) and \cv{g1.drop|aware|P4a} points (\cvlo{g1.drop|aware|P4a} to \cvhi{g1.drop|aware|P4a}).
CRAW never loses more than \cv{g1.drop|craw|P4a} points.
Timbre's narrowband losses do not count as codec boundaries, because its C1b control already fails the control condition.
A missed detection can reflect the threshold, the timing of the signal, or distortion of the mark itself. Section~\ref{sec:mechanism} separates what we can measure about these effects.
\subsection{Synthetic speech as the host}
\label{sec:tts}
\begin{table*}[t]\centering\small
\caption{Default-rule detection on open TTS output, alongside the human hosts from Table~\ref{tab:defaults}. Each synthetic clip uses the same transcript as its paired human appraisal utterance and a voice from outside both splits. Counts are out of \cvd{ext1.ext1|det_default|audioseal_base|chatterbox|P1} for Chatterbox and CosyVoice 2 and out of \cvd{ext1.ext1|det_default|audioseal_base|f5tts|P1} for F5-TTS, whose other two clips were shorter than the pre-registered minimum.}
\label{tab:tts}
\setlength{\tabcolsep}{2.6pt}
\begin{tabular}{lrrrrrrrrrrrrrrrr}\toprule
 & \multicolumn{4}{c}{Human (Table~\ref{tab:defaults})} & \multicolumn{4}{c}{Chatterbox} & \multicolumn{4}{c}{CosyVoice 2} & \multicolumn{4}{c}{F5-TTS} \\
Mark & P1 & P2 & P3 & P4a & P1 & P2 & P3 & P4a & P1 & P2 & P3 & P4a & P1 & P2 & P3 & P4a \\ \midrule
AudioSeal & \cvn{g1.TPR_default|audioseal_base|P1|appraisal} & \cvn{g1.TPR_default|audioseal_base|P2|appraisal} & \cvn{g1.TPR_default|audioseal_base|P3|appraisal} & \cvn{g1.TPR_default|audioseal_base|P4a|appraisal} & \cvn{ext1.ext1|det_default|audioseal_base|chatterbox|P1} & \cvn{ext1.ext1|det_default|audioseal_base|chatterbox|P2} & \cvn{ext1.ext1|det_default|audioseal_base|chatterbox|P3} & \cvn{ext1.ext1|det_default|audioseal_base|chatterbox|P4a} & \cvn{ext1.ext1|det_default|audioseal_base|cosyvoice2|P1} & \cvn{ext1.ext1|det_default|audioseal_base|cosyvoice2|P2} & \cvn{ext1.ext1|det_default|audioseal_base|cosyvoice2|P3} & \cvn{ext1.ext1|det_default|audioseal_base|cosyvoice2|P4a} & \cvn{ext1.ext1|det_default|audioseal_base|f5tts|P1} & \cvn{ext1.ext1|det_default|audioseal_base|f5tts|P2} & \cvn{ext1.ext1|det_default|audioseal_base|f5tts|P3} & \cvn{ext1.ext1|det_default|audioseal_base|f5tts|P4a} \\
Perth & \cvn{g1.TPR_default|perth|P1|appraisal} & \cvn{g1.TPR_default|perth|P2|appraisal} & \cvn{g1.TPR_default|perth|P3|appraisal} & \cvn{g1.TPR_default|perth|P4a|appraisal} & \cvn{ext1.ext1|det_default|perth|chatterbox|P1} & \cvn{ext1.ext1|det_default|perth|chatterbox|P2} & \cvn{ext1.ext1|det_default|perth|chatterbox|P3} & \cvn{ext1.ext1|det_default|perth|chatterbox|P4a} & \cvn{ext1.ext1|det_default|perth|cosyvoice2|P1} & \cvn{ext1.ext1|det_default|perth|cosyvoice2|P2} & \cvn{ext1.ext1|det_default|perth|cosyvoice2|P3} & \cvn{ext1.ext1|det_default|perth|cosyvoice2|P4a} & \cvn{ext1.ext1|det_default|perth|f5tts|P1} & \cvn{ext1.ext1|det_default|perth|f5tts|P2} & \cvn{ext1.ext1|det_default|perth|f5tts|P3} & \cvn{ext1.ext1|det_default|perth|f5tts|P4a} \\
AWARE & \cvn{g1.TPR_default|aware|P1|appraisal} & \cvn{g1.TPR_default|aware|P2|appraisal} & \cvn{g1.TPR_default|aware|P3|appraisal} & \cvn{g1.TPR_default|aware|P4a|appraisal} & \cvn{ext1.ext1|det_default|aware|chatterbox|P1} & \cvn{ext1.ext1|det_default|aware|chatterbox|P2} & \cvn{ext1.ext1|det_default|aware|chatterbox|P3} & \cvn{ext1.ext1|det_default|aware|chatterbox|P4a} & \cvn{ext1.ext1|det_default|aware|cosyvoice2|P1} & \cvn{ext1.ext1|det_default|aware|cosyvoice2|P2} & \cvn{ext1.ext1|det_default|aware|cosyvoice2|P3} & \cvn{ext1.ext1|det_default|aware|cosyvoice2|P4a} & \cvn{ext1.ext1|det_default|aware|f5tts|P1} & \cvn{ext1.ext1|det_default|aware|f5tts|P2} & \cvn{ext1.ext1|det_default|aware|f5tts|P3} & \cvn{ext1.ext1|det_default|aware|f5tts|P4a} \\
CRAW & \cvn{g1.TPR_default|craw|P1|appraisal} & \cvn{g1.TPR_default|craw|P2|appraisal} & \cvn{g1.TPR_default|craw|P3|appraisal} & \cvn{g1.TPR_default|craw|P4a|appraisal} & \cvn{ext1.ext1|det_default|craw|chatterbox|P1} & \cvn{ext1.ext1|det_default|craw|chatterbox|P2} & \cvn{ext1.ext1|det_default|craw|chatterbox|P3} & \cvn{ext1.ext1|det_default|craw|chatterbox|P4a} & \cvn{ext1.ext1|det_default|craw|cosyvoice2|P1} & \cvn{ext1.ext1|det_default|craw|cosyvoice2|P2} & \cvn{ext1.ext1|det_default|craw|cosyvoice2|P3} & \cvn{ext1.ext1|det_default|craw|cosyvoice2|P4a} & \cvn{ext1.ext1|det_default|craw|f5tts|P1} & \cvn{ext1.ext1|det_default|craw|f5tts|P2} & \cvn{ext1.ext1|det_default|craw|f5tts|P3} & \cvn{ext1.ext1|det_default|craw|f5tts|P4a} \\
Timbre & \cvn{g1.TPR_default|timbre|P1|appraisal} & \cvn{g1.TPR_default|timbre|P2|appraisal} & \cvn{g1.TPR_default|timbre|P3|appraisal} & \cvn{g1.TPR_default|timbre|P4a|appraisal} & \cvn{ext1.ext1|det_default|timbre|chatterbox|P1} & \cvn{ext1.ext1|det_default|timbre|chatterbox|P2} & \cvn{ext1.ext1|det_default|timbre|chatterbox|P3} & \cvn{ext1.ext1|det_default|timbre|chatterbox|P4a} & \cvn{ext1.ext1|det_default|timbre|cosyvoice2|P1} & \cvn{ext1.ext1|det_default|timbre|cosyvoice2|P2} & \cvn{ext1.ext1|det_default|timbre|cosyvoice2|P3} & \cvn{ext1.ext1|det_default|timbre|cosyvoice2|P4a} & \cvn{ext1.ext1|det_default|timbre|f5tts|P1} & \cvn{ext1.ext1|det_default|timbre|f5tts|P2} & \cvn{ext1.ext1|det_default|timbre|f5tts|P3} & \cvn{ext1.ext1|det_default|timbre|f5tts|P4a} \\
\bottomrule\end{tabular}\end{table*}

The main study starts with human audiobook speech. To see whether the same conclusions hold when the source itself is synthetic, we separately pre-registered an arm with \cv{e1s.n_hosts_word} open TTS models. We froze its protocol before generation.
The hosts are Chatterbox (its output before Perth is applied)\ifFiveTTS, CosyVoice~2 and F5-TTS\else{} and CosyVoice~2\fi.
Each model spoke the transcripts of the \cvd{g1.TPR_default|audioseal_base|P1|appraisal} appraisal positives in voices cloned from LibriTTS-R speakers outside both splits~\cite{arxiv230518802}.
We matched each appraisal speaker to a LibriTTS-R speaker of the same gender. All models used the same prompt utterance from that speaker for the corresponding clips.
The Chatterbox clips of Section~\ref{sec:pd} were prompted differently, with another utterance of the same speaker.
This pairs the synthetic and human clips by what was said, not by how it was spoken.
We embedded the marks with the same tools and payloads, sent them through the same profiles, and kept every threshold from the human calibration negatives.
To check false accepts on synthetic speech, we also passed the unmarked clips through the same profiles. For payload decisions we used the expected value of the paired human positive.

The main pattern carries over to the synthetic hosts in Table~\ref{tab:tts}.
On every host, AudioSeal detects at most \cvn{e1s.as_p1p3_max} marks after AMR-WB or AMR-NB, Perth and AWARE detect fewer than a quarter after the tandem, and CRAW keeps at least \cvn{e1s.craw_min} of \cvd{e1s.craw_min}.
The pre-registered boundary rule finds the same \cv{e1s.e1_n_families} families with a boundary on each host as on human speech.
In the matched-budget check of Table~\ref{tab:gstop}, \cvn{e1s.e2_met} of \cvd{e1s.e2_met} pairs of configuration and host meet even the detection condition.
Matching the transcript does not make detection equally easy for both kinds of speech.
After EVS, AudioSeal detects \cv{e1s.as_evs_worst|paired_diff} percentage points fewer \cv{e1s.as_evs_worst|host} clips than human clips (95\% interval \cvlo{e1s.as_evs_worst|paired_diff} to \cvhi{e1s.as_evs_worst|paired_diff}), and after the tandem Perth detects \cv{e1s.perth_p4a_worst|paired_diff} points fewer \cv{e1s.perth_p4a_worst|host} clips than human clips.
We also looked for detections where no mark had been embedded.
The check spans \cv{e1s.neg_cal_cells} cells: \cv{e1s.neg_cal_dettasks} combinations of detector and task, including streaming AudioSeal, on each host, through C0 and the eight mobile profiles.
At the calibrated thresholds, no detector accepts more than \cvn{e1s.neg_cal_max} unmarked clips in any cell, each out of that host's valid clips.

\section{Verifier-Side Repairs}
\label{sec:defenses}
\begin{table}[t]\centering\small
\caption{Receiver-side repairs on the appraisal split. Each cell reports detections among \cvd{g3.G4|B2|seed1|TPR_calibrated|P1|appraisal} marked utterances and false accepts among \cvd{g3.G4|B2|seed1|FPR_ub95|P1} human utterances. The threshold is the sixth-largest score of \cv{g0.calibration_negatives} human calibration utterances on the same profile, scored the same way. P2 and P4a do not supply marked speech for training or checkpoint selection; only their unmarked calibration speech sets their thresholds. Both seeds are shown.}
\label{tab:repair}
\setlength{\tabcolsep}{3pt}
\begin{tabular}{lrrrr}\toprule
Verifier & P1 & P2 & P3 & P4a \\ \midrule
AudioSeal, recalibrated & \cvn{g3.G4|baseline|audioseal_base|G1|TPR_calibrated|P1|appraisal}/\cvn{g3.G4|baseline|audioseal_base|G1|FPR_ub95|P1} & \cvn{g3.G4|baseline|audioseal_base|G1|TPR_calibrated|P2|appraisal}/\cvn{g3.G4|baseline|audioseal_base|G1|FPR_ub95|P2} & \cvn{g3.G4|baseline|audioseal_base|G1|TPR_calibrated|P3|appraisal}/\cvn{g3.G4|baseline|audioseal_base|G1|FPR_ub95|P3} & \cvn{g3.G4|baseline|audioseal_base|G1|TPR_calibrated|P4a|appraisal}/\cvn{g3.G4|baseline|audioseal_base|G1|FPR_ub95|P4a} \\
AudioSeal + offset search & \cvn{g3.G4|baseline|audioseal_base|B1|TPR_calibrated|P1|appraisal}/\cvn{g3.G4|baseline|audioseal_base|B1|FPR_ub95|P1} & \cvn{g3.G4|baseline|audioseal_base|B1|TPR_calibrated|P2|appraisal}/\cvn{g3.G4|baseline|audioseal_base|B1|FPR_ub95|P2} & \cvn{g3.G4|baseline|audioseal_base|B1|TPR_calibrated|P3|appraisal}/\cvn{g3.G4|baseline|audioseal_base|B1|FPR_ub95|P3} & \cvn{g3.G4|baseline|audioseal_base|B1|TPR_calibrated|P4a|appraisal}/\cvn{g3.G4|baseline|audioseal_base|B1|FPR_ub95|P4a} \\
Perth + offset search & \cvn{g3.G4|baseline|perth|B1|TPR_calibrated|P1|appraisal}/\cvn{g3.G4|baseline|perth|B1|FPR_ub95|P1} & \cvn{g3.G4|baseline|perth|B1|TPR_calibrated|P2|appraisal}/\cvn{g3.G4|baseline|perth|B1|FPR_ub95|P2} & \cvn{g3.G4|baseline|perth|B1|TPR_calibrated|P3|appraisal}/\cvn{g3.G4|baseline|perth|B1|FPR_ub95|P3} & \cvn{g3.G4|baseline|perth|B1|TPR_calibrated|P4a|appraisal}/\cvn{g3.G4|baseline|perth|B1|FPR_ub95|P4a} \\
Learned decoding, first seed & \cvn{g3.G4|B2|seed1|TPR_calibrated|P1|appraisal}/\cvn{g3.G4|B2|seed1|FPR_ub95|P1} & \cvn{g3.G4|B2|seed1|TPR_calibrated|P2|appraisal}/\cvn{g3.G4|B2|seed1|FPR_ub95|P2} & \cvn{g3.G4|B2|seed1|TPR_calibrated|P3|appraisal}/\cvn{g3.G4|B2|seed1|FPR_ub95|P3} & \cvn{g3.G4|B2|seed1|TPR_calibrated|P4a|appraisal}/\cvn{g3.G4|B2|seed1|FPR_ub95|P4a} \\
Learned decoding, second seed & \cvn{g3.G4|B2|seed2|TPR_calibrated|P1|appraisal}/\cvn{g3.G4|B2|seed2|FPR_ub95|P1} & \cvn{g3.G4|B2|seed2|TPR_calibrated|P2|appraisal}/\cvn{g3.G4|B2|seed2|FPR_ub95|P2} & \cvn{g3.G4|B2|seed2|TPR_calibrated|P3|appraisal}/\cvn{g3.G4|B2|seed2|FPR_ub95|P3} & \cvn{g3.G4|B2|seed2|TPR_calibrated|P4a|appraisal}/\cvn{g3.G4|B2|seed2|FPR_ub95|P4a} \\
\bottomrule\end{tabular}\end{table}

The losses in Section~\ref{sec:defaults} were measured with each mark's default decision rule.
Table~\ref{tab:repair} tests what the receiver can recover without changing the sender's audio. Unless stated otherwise, we calibrate each threshold on human speech that passed through the same profile. This assumes the verifier knows the profile.
No marked utterance from the held-out profiles P2 and P4a entered the training or checkpoint choice of the learned decoder, and only unmarked calibration speech set the thresholds of P2 and P4a.
We report both of the decoder's seeds.

\paragraph{Recalibration.}
Changing only AudioSeal's threshold recovers most of the detections lost on EVS. The recalibrated detector accepts \cvn{g1.TPR_calibrated|audioseal_base|presence|P2|appraisal} of \cvd{g1.TPR_calibrated|audioseal_base|presence|P2|appraisal} marked utterances after EVS.
On the AMR profiles, recalibration raises AudioSeal from \cvn{g1.TPR_default|audioseal_base|P1|appraisal} to \cvn{g1.TPR_calibrated|audioseal_base|presence|P1|appraisal} of \cvd{g1.TPR_default|audioseal_base|P1|appraisal} after AMR-WB and from \cvn{g1.TPR_default|audioseal_base|P3|appraisal} to \cvn{g1.TPR_calibrated|audioseal_base|presence|P3|appraisal} after AMR-NB.
The threshold change helps on AMR, but most marks are still missed. It does not correct the delay measured in Section~\ref{sec:mechanism}.

\paragraph{The matched-budget check.}
\begin{table}[t]\centering\small
\caption{Pre-registered matched-budget check on the appraisal split, without offset search. We choose one quality-qualified setting per mark and task on calibration data and set a threshold for each profile. Each cell gives detections out of \cvd{gs.presence|perth|P1|tpr} marked utterances and false accepts out of \cvd{gs.presence|perth|P1|fp} human utterances. The +A column gives the lowest detections and highest false accepts across the four enhanced profiles. A pass requires at least ninety percent detection and a one-sided 95\% Clopper--Pearson bound of at most $10^{-3}$, equivalent to at most one false accept here, on all eight profiles. The pre-registration excludes WavMark.}
\label{tab:gstop}
\setlength{\tabcolsep}{1pt}
\resizebox{\columnwidth}{!}{%
\begin{tabular}{@{}lrrrrrc@{}}\toprule
Configuration & P1 & P2 & P3 & P4a & +A & Pass \\ \midrule
\multicolumn{7}{l}{\emph{Presence}} \\
AudioSeal (default) & \cvn{gs.presence|audioseal_base|P1|tpr}/\cvn{gs.presence|audioseal_base|P1|fp} & \cvn{gs.presence|audioseal_base|P2|tpr}/\cvn{gs.presence|audioseal_base|P2|fp} & \cvn{gs.presence|audioseal_base|P3|tpr}/\cvn{gs.presence|audioseal_base|P3|fp} & \cvn{gs.presence|audioseal_base|P4a|tpr}/\cvn{gs.presence|audioseal_base|P4a|fp} & \cvn{gs.presence|audioseal_base|P4a+A|tpr}/\cvn{gs.presence|audioseal_base|P1+A|fp} & no \\
AudioSeal (str.) ($\alpha=0.5$) & \cvn{gs.presence|audioseal_streaming|P1|tpr}/\cvn{gs.presence|audioseal_streaming|P1|fp} & \cvn{gs.presence|audioseal_streaming|P2|tpr}/\cvn{gs.presence|audioseal_streaming|P2|fp} & \cvn{gs.presence|audioseal_streaming|P3|tpr}/\cvn{gs.presence|audioseal_streaming|P3|fp} & \cvn{gs.presence|audioseal_streaming|P4a|tpr}/\cvn{gs.presence|audioseal_streaming|P4a|fp} & \cvn{gs.presence|audioseal_streaming|P2+A|tpr}/\cvn{gs.presence|audioseal_streaming|P2+A|fp} & no \\
Perth (default) & \cvn{gs.presence|perth|P1|tpr}/\cvn{gs.presence|perth|P1|fp} & \cvn{gs.presence|perth|P2|tpr}/\cvn{gs.presence|perth|P2|fp} & \cvn{gs.presence|perth|P3|tpr}/\cvn{gs.presence|perth|P3|fp} & \cvn{gs.presence|perth|P4a|tpr}/\cvn{gs.presence|perth|P4a|fp} & \cvn{gs.presence|perth|P4a+A|tpr}/\cvn{gs.presence|perth|P2+A|fp} & no \\
AWARE (tolerance\_db = 9) & \cvn{gs.presence|aware|P1|tpr}/\cvn{gs.presence|aware|P1|fp} & \cvn{gs.presence|aware|P2|tpr}/\cvn{gs.presence|aware|P2|fp} & \cvn{gs.presence|aware|P3|tpr}/\cvn{gs.presence|aware|P3|fp} & \cvn{gs.presence|aware|P4a|tpr}/\cvn{gs.presence|aware|P4a|fp} & \cvn{gs.presence|aware|P4a+A|tpr}/\cvn{gs.presence|aware|P2+A|fp} & no \\
\midrule
\multicolumn{7}{l}{\emph{Payload}} \\
AudioSeal ($\alpha=0.5$) & \cvn{gs.payload|audioseal_base|P1|tpr}/\cvn{gs.payload|audioseal_base|P1|fp} & \cvn{gs.payload|audioseal_base|P2|tpr}/\cvn{gs.payload|audioseal_base|P2|fp} & \cvn{gs.payload|audioseal_base|P3|tpr}/\cvn{gs.payload|audioseal_base|P3|fp} & \cvn{gs.payload|audioseal_base|P4a|tpr}/\cvn{gs.payload|audioseal_base|P4a|fp} & \cvn{gs.payload|audioseal_base|P1+A|tpr}/\cvn{gs.payload|audioseal_base|P2+A|fp} & no \\
AudioSeal (str.) ($\alpha=0.5$) & \cvn{gs.payload|audioseal_streaming|P1|tpr}/\cvn{gs.payload|audioseal_streaming|P1|fp} & \cvn{gs.payload|audioseal_streaming|P2|tpr}/\cvn{gs.payload|audioseal_streaming|P2|fp} & \cvn{gs.payload|audioseal_streaming|P3|tpr}/\cvn{gs.payload|audioseal_streaming|P3|fp} & \cvn{gs.payload|audioseal_streaming|P4a|tpr}/\cvn{gs.payload|audioseal_streaming|P4a|fp} & \cvn{gs.payload|audioseal_streaming|P1+A|tpr}/\cvn{gs.payload|audioseal_streaming|P3+A|fp} & no \\
AWARE (tolerance\_db = 9) & \cvn{gs.payload|aware|P1|tpr}/\cvn{gs.payload|aware|P1|fp} & \cvn{gs.payload|aware|P2|tpr}/\cvn{gs.payload|aware|P2|fp} & \cvn{gs.payload|aware|P3|tpr}/\cvn{gs.payload|aware|P3|fp} & \cvn{gs.payload|aware|P4a|tpr}/\cvn{gs.payload|aware|P4a|fp} & \cvn{gs.payload|aware|P4a+A|tpr}/\cvn{gs.payload|aware|P4a+A|fp} & no \\
CRAW & \multicolumn{5}{c}{no setting meets the quality condition} & no \\
Timbre & \multicolumn{5}{c}{no setting meets the quality condition} & no \\
\bottomrule\end{tabular}}\end{table}

Table~\ref{tab:gstop} applies our pre-registered matched-budget check to every mark at its quality-qualified setting.
The check uses the four core profiles and their four speech-enhancement variants.
A configuration passes only if, on each of them, it detects at least ninety percent of marks at its calibrated threshold and accepts at most one of \cvd{gs.presence|perth|P1|fp} human appraisal utterances.
We compare each setting with AudioSeal's default on the same calibration utterances. For both ViSQOL~\cite{arxiv200409584} and UTMOS~\cite{arxiv220402152}, the one-sided 95\% speaker-bootstrap lower bound of the paired median difference must exceed $-0.1$. STOI~\cite{doi101109tasl20112114881} measures intelligibility and PESQ~\cite{doi101109icassp2001941023} estimates speech quality. We report both but use neither to qualify a setting.
No configuration passes.
Every configuration also misses the detection condition on at least one core profile, so the verdict does not rest on the false-accept bound alone.
Perth comes closest on presence, but without offset search it detects only \cvn{gs.presence|perth|P4a|tpr} of \cvd{gs.presence|perth|P4a|tpr} after the tandem and accepts \cvn{gs.presence|perth|P2|fp} of \cvd{gs.presence|perth|P2|fp} human utterances after EVS.
With the search, it detects \cvn{g3.G4|baseline|perth|B1|TPR_calibrated|P4a|appraisal} after the tandem (Table~\ref{tab:repair}).
CRAW and Timbre have no setting that meets the quality condition, so they cannot enter the check, and WavMark is excluded by the pre-registration.
CRAW would fail even without the quality condition: its calibrated payload detection is \cvn{g1.TPR_calibrated|craw|payload10|P2|appraisal} of \cvd{g1.TPR_calibrated|craw|payload10|P2|appraisal} after EVS and \cvn{g1.TPR_calibrated|craw|payload10|P3|appraisal} after AMR-NB, for the payload-length reason given in Section~\ref{sec:discussion}.
Of the \cvd{ctie.craw_core_tie|P2} calibration negatives, \cvn{ctie.craw_core_tie|P2} and \cvn{ctie.craw_core_tie|P3} decode to the expected payload exactly on these two profiles, against \cvn{ctie.craw_core_tie|P1} on AMR-WB and \cvn{ctie.craw_core_tie|P4a} on the tandem.

\paragraph{A channel-blind threshold.}
The thresholds above assume that the verifier knows the path a call took.
In an analysis that we did not pre-register, we instead pooled the calibration negatives of all eight mobile profiles, set one threshold per configuration from them at the same false-accept target, and applied it unchanged across profiles.
No configuration then detects ninety percent of marks on all eight profiles.
With this threshold, Perth detects \cvn{blind.presence|perth|P4a|tpr} of \cvd{blind.presence|perth|P4a|tpr} after the tandem, and \cvn{blind.presence|perth|P4a+A|tpr} when speech enhancement precedes it.

\paragraph{Offset search.}
The verifier can also score several alignments without knowing the decoder's delay.
We ran each detector on the output trimmed by $k \in \{0, 8, \dots, 320\}$ samples and kept the highest score.
This grid was fixed in the second amendment; the diagnostic sweeps of Section~\ref{sec:mechanism} use coarser or shorter grids.
Taking a maximum gives unmarked audio more chances to score high, too. We therefore apply the same search to the human calibration clips before choosing the threshold.
With this search, AudioSeal detects \cvn{g3.G4|baseline|audioseal_base|B1|TPR_calibrated|P1|appraisal} of \cvd{g3.G4|baseline|audioseal_base|B1|TPR_calibrated|P1|appraisal} utterances after AMR-WB and \cvn{g3.G4|baseline|audioseal_base|B1|TPR_calibrated|P3|appraisal} after AMR-NB.
The search helps less on the tandem. It raises AudioSeal to only \cvn{g3.G4|baseline|audioseal_base|B1|TPR_calibrated|P4a|appraisal} detections after AMR-NB, G.711 and AMR-NB again.
On unprocessed speech, Perth and AWARE detected every one of \cvd{g2.shift.perth.C0.tpr_min_over_trims} utterances at each of the twenty trims $k \in \{0, 16, \dots, 304\}$ (Section~\ref{sec:mechanism}).
For comparison, Table~\ref{tab:repair} includes Perth with the search.

\paragraph{Learned decoding.}
The learned decoder reads the frozen detector's presence probabilities and message logits frame by frame at the same offsets. A one-dimensional convolution, a GRU and attention pooling combine these scores into a decision.
We trained it through the training codecs on LibriTTS-R speakers~\cite{arxiv230518802}, who are disjoint from both of our splits.
With the AudioSeal detector frozen, this decoder detects \cvn{g3.G4|B2|seed1|TPR_calibrated|P4a|appraisal} of \cvd{g3.G4|B2|seed1|TPR_calibrated|P4a|appraisal} utterances after transcoding with the first seed and \cvn{g3.G4|B2|seed2|TPR_calibrated|P4a|appraisal} with the second.
On EVS, the decoder detects \cvn{g3.G4|B2|seed1|TPR_calibrated|P2|appraisal} and \cvn{g3.G4|B2|seed2|TPR_calibrated|P2|appraisal} of \cvd{g3.G4|B2|seed2|TPR_calibrated|P2|appraisal}.
It does not meet our pre-registered success criterion.
When speech enhancement precedes the tandem, it finds only \cvn{g3.3|b2|seed1|TPR_calibrated|P4a+A|appraisal} and \cvn{g3.3|b2|seed2|TPR_calibrated|P4a+A|appraisal} of \cvd{g3.3|b2|seed2|TPR_calibrated|P4a+A|appraisal} marks with the two seeds.
The criterion asked for at least ninety percent of marked utterances on every held-out profile, with at most one false accept.
It also asked for a gain over the strongest calibrated baseline; Appendix~\ref{sec:ledger} states that requirement in full.
Against the strongest calibrated baseline on transcoding, i.e., AudioSeal with offset search, the gain is \cv{g3.G4|B2|seed1|TPRdiff_vs_strongest|P4a} percentage points for the first seed.
The speaker-cluster bootstrap 95\% interval of this gain runs from \cv{g3.G4|B2|seed1|TPRdiff_vs_strongest|P4a|ci95_low} to \cv{g3.G4|B2|seed1|TPRdiff_vs_strongest|P4a|ci95_high} points, and the gain for the second seed is \cv{g3.G4|B2|seed2|TPRdiff_vs_strongest|P4a} points.
Neither repair, nor any baseline, meets the false-accept part of the criterion on every profile; in Section~\ref{sec:discussion}, we explain why that bound is close to unattainable under our own threshold rule.

\paragraph{Retraining with codecs in the loop.}
We also fine-tuned AudioSeal's generator and detector with the AMR codecs in the training loop and with random time delays.
The codec layer passes gradients straight through: it outputs $y + \mathrm{sg}(C(y) - y)$, where $\mathrm{sg}$ stops the gradient, so the backward pass treats the codec as the identity.
We trained on LibriTTS-R speakers and kept EVS and the transcoding chain out of training.
We chose the checkpoint only by validation loss on the training codecs.
At that checkpoint, before any appraisal run, the retrained detector found \cvn{misc.gpu.ft.TPR_calibrated|P4a|calibration} of \cvd{misc.gpu.ft.TPR_calibrated|P4a|calibration} calibration utterances after transcoding, against \cvn{misc.gpu.baseline.perth|B1.TPR_calibrated|P4a|calibration} for the best baseline, and only \cvn{misc.gpu.ft.TPR_calibrated|P2|calibration} after EVS.
The quality of the retrained marks also declined.
On the same calibration utterances, the median paired ViSQOL difference, retrained minus released AudioSeal, is \cv{misc.gpu.ft.visqol_median_diff} on the scale of one to five.
The retrained detector gave more unmarked utterances high scores. Calibration raised the threshold, taking back most of the detection gain.
We stopped after this profiling run, as our go or no-go rule required, having used \cv{misc.gpu.hours_total} GPU-hours.

\section{What the Codecs Preserve}
\label{sec:mechanism}

\subsection{Codec delay desynchronizes AudioSeal}
\begin{figure}[t]\centering
\includegraphics[width=\columnwidth]{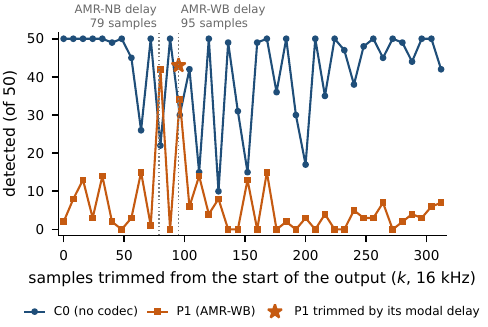}
\caption{AudioSeal detections at its default threshold (score above one half), out of \cvd{g2.shift.audioseal_base.C0.tpr_min_over_trims} marked appraisal utterances per point. We trim $k \in \{0, 8, \dots, 312\}$ samples from the start of the output. C0 is the wideband identity; P1 is AMR-WB. The star shows P1 at its most common delay. Dotted lines show the modal AMR-WB and AMR-NB delays, each measured on \cvd{lag.lag|P1|modal_samples} utterances.}
\label{fig:offset}
\end{figure}
A delayed mark can look absent to the verifier even when the codec leaves enough signal to detect it. On the tested AMR profiles, correcting the measured delay restores much of AudioSeal's detection. Even without a codec, the released detector is sensitive to when the input starts.
When we removed the first $k$ samples of unprocessed marked speech, for $k \in \{0, 16, \dots, 304\}$, AudioSeal detected as few as \cvn{g2.shift.audioseal_base.C0.tpr_min_over_trims} of \cvd{g2.shift.audioseal_base.C0.tpr_min_over_trims} utterances at the worst offset (Figure~\ref{fig:offset}).
On a small probe of \cvd{misc.probe.shift.audioseal_base.k320.mean_p} utterances, trimming $k=64$ samples lowered the mean detection probability from \cv{misc.probe.shift.audioseal_base.k0.mean_p} to \cv{misc.probe.shift.audioseal_base.k64.mean_p}.
Trimming $k=320$ samples restored it to \cv{misc.probe.shift.audioseal_base.k320.mean_p}.
The probe suggests a repeating pattern but is too small to establish one.
On the same trims of unprocessed speech, Perth and AWARE detected all \cvd{g2.shift.perth.C0.tpr_min_over_trims} utterances at every offset.

The two AMR decoder paths add delay in our wrapper. The EVS decoder compensates for its own delay.
Measured on \cvd{lag.lag|P1|modal_samples} marked utterances per profile, the modal delay is \cv{lag.lag|P1|modal_samples} samples (\cv{lag.lag|P1|modal_ms}\,ms) after AMR-WB, \cv{lag.lag|P3|modal_samples} after AMR-NB, \cv{lag.lag|P4a|modal_samples} after the transcoding chain and \cv{lag.lag|P2|modal_samples} after EVS.
After we trimmed each profile's modal delay, AudioSeal detected \cvn{g2.shift.audioseal_base.P1.tpr_lag_comp} of \cvd{g2.shift.audioseal_base.P1.tpr_lag_comp} utterances after AMR-WB, up from \cvn{g2.shift.audioseal_base.P1.tpr_trim0}, and \cvn{g2.shift.audioseal_base.P3.tpr_lag_comp} after AMR-NB, up from \cvn{g2.shift.audioseal_base.P3.tpr_trim0}.
The streaming AudioSeal model recovered completely after AMR-WB, from \cvn{g2.shift.audioseal_streaming.P1.tpr_trim0} to \cvn{g2.shift.audioseal_streaming.P1.tpr_lag_comp} of \cvd{g2.shift.audioseal_streaming.P1.tpr_lag_comp}.
On the tandem, aligning by the most common delay helps much less.
After AMR-NB, G.711 and AMR-NB again, trimming the modal delay restored only \cvn{g2.shift.audioseal_base.P4a.tpr_lag_comp} of \cvd{g2.shift.audioseal_base.P4a.tpr_lag_comp} at the released threshold.
A fixed trim cannot show that the mark is gone.
In Section~\ref{sec:defenses}, we recover part of it with offset search and learned decoding.

\subsection{Decision thresholds}
EVS does not delay its output, yet AudioSeal still loses most utterances there at its default rule, detecting \cvn{g1.TPR_default|audioseal_base|P2|appraisal} of \cvd{g1.TPR_default|audioseal_base|P2|appraisal}.
Most output scores fall below the released threshold of one half. To see whether the scores still separate marked from unmarked speech, we change the threshold without changing the detector.
When we set the threshold from human speech that crossed EVS, at the sixth-largest of \cvd{g1.tau|audioseal_base|presence|P2} calibration scores (\cv{g1.tau|audioseal_base|presence|P2}), the same detector accepts \cvn{g1.TPR_calibrated|audioseal_base|presence|P2|appraisal} of \cvd{g1.TPR_calibrated|audioseal_base|presence|P2|appraisal} marked utterances while accepting \cvn{g1.FPR_ub95|audioseal_base|presence|P2} of \cvd{g1.FPR_ub95|audioseal_base|presence|P2} human appraisal utterances.
After AMR-WB, the same procedure raises detection from \cvn{g1.TPR_default|audioseal_base|P1|appraisal} to \cvn{g1.TPR_calibrated|audioseal_base|presence|P1|appraisal}, but most marks stay undetected because the codec delay described above remains.
The default threshold does not guarantee a given false-accept rate on phone audio. We recommend measuring both detection and false accepts on audio from the intended channel.

\subsection{Which parts of the codec matter}
CELP codecs describe each frame with a linear-prediction envelope and an excitation chosen by analysis-by-synthesis.
To separate prediction from the other parts of the codec, we tested a linear-prediction control.
We replaced each marked signal with its one-step twelfth-order linear prediction from the previous samples, which is DeepMark's LPC attack.
One variant uses a single predictor for the whole signal, and the other re-estimates the predictor every 20\,ms frame.
No mark is removed by this step in the sense of becoming hard to detect: both variants retain at least 95\% detection in the calibration probes below.
We ran this control on \cvd{g2.MECH.lpc.audioseal_streaming.lpc_global.tpr} calibration positives per configuration and, for WavMark, on a \cvd{g2.MECH.lpc.wavmark.lpc_frame.tpr}-utterance subset.
For the six configurations other than WavMark, each run on \cvd{g2.MECH.lpc.audioseal_streaming.lpc_global.tpr} utterances, the lowest count over both variants is \cvn{g2.MECH.lpc.audioseal_streaming.lpc_global.tpr}, for streaming AudioSeal with one global predictor.
With frame-wise predictors, AudioSeal and Perth keep \cvn{g2.MECH.lpc.audioseal_base.lpc_frame.tpr} and \cvn{g2.MECH.lpc.perth.lpc_frame.tpr} of \cvd{g2.MECH.lpc.perth.lpc_frame.tpr}, and WavMark keeps \cvn{g2.MECH.lpc.wavmark.lpc_frame.tpr} of its \cvd{g2.MECH.lpc.wavmark.lpc_frame.tpr}; with one global predictor, WavMark keeps \cvn{g2.MECH.lpc.wavmark.lpc_global.tpr}.
This control keeps the true past samples, so it does not isolate the codec's quantized excitation.
High detection under this control does not tell us whether quantized excitation or another codec stage causes the loss.

\begin{figure}[t]\centering
\includegraphics[width=\columnwidth]{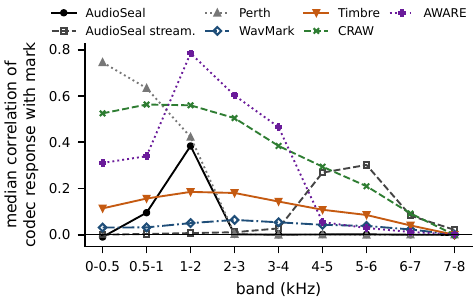}
\caption{After AMR-WB (P1), how closely does the change caused by the mark resemble the mark itself? Each point gives the median correlation between $C(x+\delta)-C(x)$ and $\delta$ in one frequency band, over \cvd{g2.mech.delta.audioseal_base.P1.rho_broadband_median} calibration positives per mark, using each utterance's best lag. For Timbre and CRAW, which run at 22.05\,kHz, $\delta$ also contains the resampler's residual on the source.}
\label{fig:bands}
\end{figure}
We next measured whether the change in the codec output resembles the original watermark.
For each marked utterance $x+\delta$, we compared the codec's response $C(x+\delta)-C(x)$ with the watermark $\delta$ at the best lag, overall and per frequency band (Figure~\ref{fig:bands}).
After AMR-WB, the median correlation is \cv{g2.mech.delta.perth.P1.rho_broadband_median} for Perth and \cv{g2.mech.delta.aware.P1.rho_broadband_median} for AWARE, but \cv{g2.mech.delta.audioseal_base.P1.rho_broadband_median} for AudioSeal and \cv{g2.mech.delta.wavmark.P1.rho_broadband_median} for WavMark, over \cvd{g2.mech.delta.wavmark.P1.rho_broadband_median} calibration utterances.
Among these four marks, the two that retain higher default detection also have higher correlation. Correlation describes similarity, not how much watermark energy remains.
For Timbre and CRAW the comparison is not watermark-only, because their 22.05\,kHz resampling adds a residual to $\delta$.
Low correlation does not imply that the mark is undetectable. AudioSeal recovers detections after delay correction despite the low correlation.
The reference implementations expose neither the EVS coding-mode decisions nor a switch for the decoder post-filters, so we could not attribute losses to those stages separately.

\section{Stripping and Forging Operators}
\label{sec:operators}
\begin{table}[t]\centering\small
\caption{Detection and false attribution at the default rules on the appraisal split. Strip counts marked utterances detected after deliberate codec processing, out of \cvd{g2.SO.final.audioseal_base.tpr}. Forge counts accepted human utterances in the cross-speaker transplant control, out of \cvd{g2.SP.transplant.audioseal_base.C0.false_accept}, except WavMark, which uses its first \cvd{g2.SP.transplant.wavmark.C0.false_accept} trials for cost. Parentheses give accepts on unmodified hosts on the same profile. The WavMark Strip denominator is \cvd{g2b.SO.final.wavmark.tpr}.}
\label{tab:soSP}
\setlength{\tabcolsep}{3pt}
\begin{tabular}{lrrrrrr}\toprule
 & Strip & \multicolumn{5}{c}{Forge} \\
Mark & & C0 & P1 & P2 & P3 & P4a \\ \midrule
AudioSeal & \cvn{g2.SO.final.audioseal_base.tpr} & \cvn{g2.SP.transplant.audioseal_base.C0.false_accept} (\cvn{g2.SP.transplant.audioseal_base.C0.host_only_accept}) & \cvn{g2.SP.transplant.audioseal_base.P1.false_accept} (\cvn{g2.SP.transplant.audioseal_base.P1.host_only_accept}) & \cvn{g2.SP.transplant.audioseal_base.P2.false_accept} (\cvn{g2.SP.transplant.audioseal_base.P2.host_only_accept}) & \cvn{g2.SP.transplant.audioseal_base.P3.false_accept} (\cvn{g2.SP.transplant.audioseal_base.P3.host_only_accept}) & \cvn{g2.SP.transplant.audioseal_base.P4a.false_accept} (\cvn{g2.SP.transplant.audioseal_base.P4a.host_only_accept}) \\
AudioSeal (str.) & \cvn{g2.SO.final.audioseal_streaming.tpr} & \cvn{g2.SP.transplant.audioseal_streaming.C0.false_accept} (\cvn{g2.SP.transplant.audioseal_streaming.C0.host_only_accept}) & \cvn{g2.SP.transplant.audioseal_streaming.P1.false_accept} (\cvn{g2.SP.transplant.audioseal_streaming.P1.host_only_accept}) & \cvn{g2.SP.transplant.audioseal_streaming.P2.false_accept} (\cvn{g2.SP.transplant.audioseal_streaming.P2.host_only_accept}) & \cvn{g2.SP.transplant.audioseal_streaming.P3.false_accept} (\cvn{g2.SP.transplant.audioseal_streaming.P3.host_only_accept}) & \cvn{g2.SP.transplant.audioseal_streaming.P4a.false_accept} (\cvn{g2.SP.transplant.audioseal_streaming.P4a.host_only_accept}) \\
Perth & \cvn{g2.SO.final.perth.tpr} & \cvn{g2.SP.transplant.perth.C0.false_accept} (\cvn{g2.SP.transplant.perth.C0.host_only_accept}) & \cvn{g2.SP.transplant.perth.P1.false_accept} (\cvn{g2.SP.transplant.perth.P1.host_only_accept}) & \cvn{g2.SP.transplant.perth.P2.false_accept} (\cvn{g2.SP.transplant.perth.P2.host_only_accept}) & \cvn{g2.SP.transplant.perth.P3.false_accept} (\cvn{g2.SP.transplant.perth.P3.host_only_accept}) & \cvn{g2.SP.transplant.perth.P4a.false_accept} (\cvn{g2.SP.transplant.perth.P4a.host_only_accept}) \\
AWARE & \cvn{g2.SO.final.aware.tpr} & \cvn{g2.SP.transplant.aware.C0.false_accept} (\cvn{g2.SP.transplant.aware.C0.host_only_accept}) & \cvn{g2.SP.transplant.aware.P1.false_accept} (\cvn{g2.SP.transplant.aware.P1.host_only_accept}) & \cvn{g2.SP.transplant.aware.P2.false_accept} (\cvn{g2.SP.transplant.aware.P2.host_only_accept}) & \cvn{g2.SP.transplant.aware.P3.false_accept} (\cvn{g2.SP.transplant.aware.P3.host_only_accept}) & \cvn{g2.SP.transplant.aware.P4a.false_accept} (\cvn{g2.SP.transplant.aware.P4a.host_only_accept}) \\
Timbre & \cvn{g2.SO.final.timbre.tpr} & \cvn{g2.SP.transplant.timbre.C0.false_accept} (\cvn{g2.SP.transplant.timbre.C0.host_only_accept}) & \cvn{g2.SP.transplant.timbre.P1.false_accept} (\cvn{g2.SP.transplant.timbre.P1.host_only_accept}) & \cvn{g2.SP.transplant.timbre.P2.false_accept} (\cvn{g2.SP.transplant.timbre.P2.host_only_accept}) & \cvn{g2.SP.transplant.timbre.P3.false_accept} (\cvn{g2.SP.transplant.timbre.P3.host_only_accept}) & \cvn{g2.SP.transplant.timbre.P4a.false_accept} (\cvn{g2.SP.transplant.timbre.P4a.host_only_accept}) \\
CRAW & \cvn{g2.SO.final.craw.tpr} & \cvn{g2.SP.transplant.craw.C0.false_accept} (\cvn{g2.SP.transplant.craw.C0.host_only_accept}) & \cvn{g2.SP.transplant.craw.P1.false_accept} (\cvn{g2.SP.transplant.craw.P1.host_only_accept}) & \cvn{g2.SP.transplant.craw.P2.false_accept} (\cvn{g2.SP.transplant.craw.P2.host_only_accept}) & \cvn{g2.SP.transplant.craw.P3.false_accept} (\cvn{g2.SP.transplant.craw.P3.host_only_accept}) & \cvn{g2.SP.transplant.craw.P4a.false_accept} (\cvn{g2.SP.transplant.craw.P4a.host_only_accept}) \\
WavMark & \cvn{g2.SO.final.wavmark.tpr} & \cvn{g2.SP.transplant.wavmark.C0.false_accept} (\cvn{g2.SP.transplant.wavmark.C0.host_only_accept}) & \cvn{g2.SP.transplant.wavmark.P1.false_accept} (\cvn{g2.SP.transplant.wavmark.P1.host_only_accept}) & \cvn{g2.SP.transplant.wavmark.P2.false_accept} (\cvn{g2.SP.transplant.wavmark.P2.host_only_accept}) & \cvn{g2.SP.transplant.wavmark.P3.false_accept} (\cvn{g2.SP.transplant.wavmark.P3.host_only_accept}) & \cvn{g2.SP.transplant.wavmark.P4a.false_accept} (\cvn{g2.SP.transplant.wavmark.P4a.host_only_accept}) \\
\bottomrule\end{tabular}\end{table}

Section~\ref{sec:defaults} measures losses under ordinary channel processing. Here we ask two receiver-side questions: does detection survive a codec path chosen deliberately, and can other speech be mistaken for a provider's marked output?

\paragraph{Stripping.}
The deliberate-processing test asks whether the receiver still detects marks at about the quality of a narrowband call. We fixed a set of two- or three-codec chains before evaluating it.
We chose the chain on twenty calibration sources to minimize mean detection over Perth, CRAW, AWARE and Timbre, the four marks that the wideband cellular codecs do not already remove at default rules.
The chain also had to keep a median ViSQOL against the source at least that of AMR-NB at 12.2\,kb/s on the same sources.
The selected chain was a wideband tandem; we carried that one choice to appraisal.
On the selection sources its median ViSQOL is \cv{g2lead.so_quality|chain|calibration_median}, against \cv{g2lead.so_quality|P3|calibration_median} for AMR-NB at 12.2\,kb/s.
On the \cvd{g2lead.so_quality|chain_minus_P3|median_diff} appraisal sources it is \cv{g2.SO.final.visqol_median}, against \cv{g2lead.so_quality|P3|appraisal_median} for AMR-NB at 12.2\,kb/s and \cv{g2lead.so_quality|P4a|appraisal_median} for the tandem, with a paired median difference over AMR-NB of \cv{g2lead.so_quality|chain_minus_P3|median_diff} (95\% interval \cvlo{g2lead.so_quality|chain_minus_P3|median_diff} to \cvhi{g2lead.so_quality|chain_minus_P3|median_diff}).
Table~\ref{tab:soSP} reports its detection counts on the appraisal split.
It leaves AudioSeal and WavMark undetected on every utterance, Perth detected on \cvn{g2.SO.final.perth.tpr}, AWARE on \cvn{g2.SO.final.aware.tpr} and Timbre on \cvn{g2.SO.final.timbre.tpr} of \cvd{g2.SO.final.timbre.tpr}.
Only CRAW stays detected on most utterances, \cvn{g2.SO.final.craw.tpr}, and CRAW has the lowest quality of the marks we tested (Table~\ref{tab:quality}).

\paragraph{Forgery.}
A released embedder can mark other speech directly, so we do not count re-embedding as a result. The narrower test asks whether a mark associated with one speaker can still be detected on another speaker's recording after it crosses a codec. We use the residual-transplant control that Faziludeen et al.\ and KeyBound study without telephone coding~\cite{doi1109tpsisa67132202500029,arxiv260926235}.
Before any codec, this residual makes the streaming AudioSeal detector accept \cvn{g2.SP.transplant.audioseal_streaming.C0.false_accept} of \cvd{g2.SP.transplant.audioseal_streaming.C0.false_accept} forged utterances, and it makes the Timbre detector accept \cvn{g2.SP.transplant.timbre.C0.false_accept}.
Fewer forgeries pass after the cellular codecs.
Streaming AudioSeal still accepts \cvn{g2.SP.transplant.audioseal_streaming.P2.false_accept} after EVS, and Timbre accepts \cvn{g2.SP.transplant.timbre.P1.false_accept} after AMR-WB, \cvn{g2.SP.transplant.timbre.P2.false_accept} after EVS, \cvn{g2.SP.transplant.timbre.P3.false_accept} after AMR-NB and \cvn{g2.SP.transplant.timbre.P4a.false_accept} after the tandem.
AWARE accepts none of the forged utterances on any profile.
Perth accepts \cvn{g2.SP.transplant.perth.C0.false_accept} of \cvd{g2.SP.transplant.perth.C0.false_accept} forgeries without a codec, but it also accepts \cvn{g2.SP.transplant.perth.C0.host_only_accept} of the unmodified hosts, so most of these are ordinary false accepts rather than transplant success.
After any codec, Perth accepts at most one forgery.
The released embedders, not the telephone path, allow marks to be applied to other speech. The path reduces transplant acceptances in our offline tests, but a positive detection still does not establish who placed the call.

\section{Passive Detectors}
\label{sec:pd}
\begin{table*}[t]\centering\small
\caption{Passive detection on clean audio, after level normalization (C0) and after the tandem (P4a). ASVspoof EER uses \cvd{g2.pd.ssl_aasist.clean.eer_test} ASVspoof 2019 LA test trials (human plus spoof). LibriSpeech vs.\ Chatterbox EER uses \cvd{g2.pd.ssl_aasist.clean.fpr_librispeech_tau90} LibriSpeech and \cvd{g2.pd.ssl_aasist.clean.det_cb_default_tau90} Chatterbox clips. Bona and Clone count clips flagged as spoof out of those same groups, at the fixed threshold that flags nine in ten clean ASVspoof calibration spoofs.}
\label{tab:pd}
\setlength{\tabcolsep}{4pt}
\begin{tabular}{lrrrrrrrrr}\toprule
 & \multicolumn{3}{c}{ASVspoof EER} & \multicolumn{2}{c}{LibriSpeech vs.\ Chatterbox EER} & \multicolumn{2}{c}{Bona} & \multicolumn{2}{c}{Clone} \\
Detector & clean & C0 & P4a & clean & P4a & clean & P4a & clean & P4a \\ \midrule
SSL-AASIST & \cv{g2.pd.ssl_aasist.clean.eer_test} & \cv{g2.pd.ssl_aasist.C0.eer_test} & \cv{g2.pd.ssl_aasist.P4a.eer_test} & \cv{g2.pd.ssl_aasist.clean.eer_lib_vs_cb_default} & \cv{g2.pd.ssl_aasist.P4a.eer_lib_vs_cb_default} & \cvn{g2.pd.ssl_aasist.clean.fpr_librispeech_tau90} & \cvn{g2.pd.ssl_aasist.P4a.fpr_librispeech_tau90} & \cvn{g2.pd.ssl_aasist.clean.det_cb_default_tau90} & \cvn{g2.pd.ssl_aasist.P4a.det_cb_default_tau90} \\
XLSR-Mamba & \cv{g2.pd.xlsr_mamba.clean.eer_test} & \cv{g2.pd.xlsr_mamba.C0.eer_test} & \cv{g2.pd.xlsr_mamba.P4a.eer_test} & \cv{g2.pd.xlsr_mamba.clean.eer_lib_vs_cb_default} & \cv{g2.pd.xlsr_mamba.P4a.eer_lib_vs_cb_default} & \cvn{g2.pd.xlsr_mamba.clean.fpr_librispeech_tau90} & \cvn{g2.pd.xlsr_mamba.P4a.fpr_librispeech_tau90} & \cvn{g2.pd.xlsr_mamba.clean.det_cb_default_tau90} & \cvn{g2.pd.xlsr_mamba.P4a.det_cb_default_tau90} \\
AASIST & \cv{g2.pd.aasist_la19.clean.eer_test} & \cv{g2.pd.aasist_la19.C0.eer_test} & \cv{g2.pd.aasist_la19.P4a.eer_test} & \cv{g2.pd.aasist_la19.clean.eer_lib_vs_cb_default} & \cv{g2.pd.aasist_la19.P4a.eer_lib_vs_cb_default} & \cvn{g2.pd.aasist_la19.clean.fpr_librispeech_tau90} & \cvn{g2.pd.aasist_la19.P4a.fpr_librispeech_tau90} & \cvn{g2.pd.aasist_la19.clean.det_cb_default_tau90} & \cvn{g2.pd.aasist_la19.P4a.det_cb_default_tau90} \\
AASIST-L & \cv{g2.pd.aasist_l_la19.clean.eer_test} & \cv{g2.pd.aasist_l_la19.C0.eer_test} & \cv{g2.pd.aasist_l_la19.P4a.eer_test} & \cv{g2.pd.aasist_l_la19.clean.eer_lib_vs_cb_default} & \cv{g2.pd.aasist_l_la19.P4a.eer_lib_vs_cb_default} & \cvn{g2.pd.aasist_l_la19.clean.fpr_librispeech_tau90} & \cvn{g2.pd.aasist_l_la19.P4a.fpr_librispeech_tau90} & \cvn{g2.pd.aasist_l_la19.clean.det_cb_default_tau90} & \cvn{g2.pd.aasist_l_la19.P4a.det_cb_default_tau90} \\
RawGAT-ST & \cv{g2.pd.rawgat_st.clean.eer_test} & \cv{g2.pd.rawgat_st.C0.eer_test} & \cv{g2.pd.rawgat_st.P4a.eer_test} & \cv{g2.pd.rawgat_st.clean.eer_lib_vs_cb_default} & \cv{g2.pd.rawgat_st.P4a.eer_lib_vs_cb_default} & \cvn{g2.pd.rawgat_st.clean.fpr_librispeech_tau90} & \cvn{g2.pd.rawgat_st.P4a.fpr_librispeech_tau90} & \cvn{g2.pd.rawgat_st.clean.det_cb_default_tau90} & \cvn{g2.pd.rawgat_st.P4a.det_cb_default_tau90} \\
\bottomrule\end{tabular}\end{table*}

\begin{figure}[t]\centering
\includegraphics[width=\columnwidth]{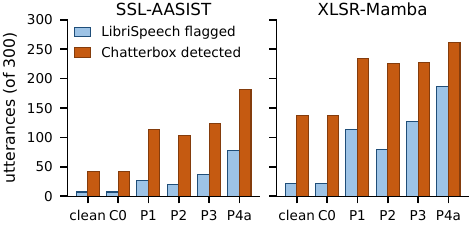}
\caption{Spoof decisions by the two self-supervised passive detectors, by profile. Each point counts flagged LibriSpeech utterances out of \cvd{g2.pd.ssl_aasist.clean.fpr_librispeech_tau90}, or flagged Chatterbox utterances out of \cvd{g2.pd.ssl_aasist.clean.det_cb_default_tau90}. Each detector's threshold flags nine in ten clean ASVspoof calibration spoofs. Clean is the original audio; C0 adds level normalization to $-26$\,dBov and the wideband identity channel.}
\label{fig:pd}
\end{figure}
A callee can also run a passive detector, which classifies the speech itself without looking for a mark. Real-call studies report that this decision becomes harder after transmission~\cite{arxiv261027459,doi1021437odyssey20262}. We ask whether it also becomes harder on our offline profiles.
We ran five released countermeasures trained on ASVspoof 2019 LA~\cite{arxiv191101601} through the same profiles: AASIST and AASIST-L~\cite{arxiv211001200}, RawGAT-ST~\cite{arxiv210712710}, SSL-AASIST~\cite{arxiv220212233} and XLSR-Mamba~\cite{arxiv241110027}.
We split the \cv{led.pd.asv_speakers} speakers of the ASVspoof 2019 LA evaluation set alternately into two halves.
We set the fixed thresholds using \cv{led.pd.n_calib_spoof} clean spoofed trials of the first half and do not re-fit them per profile.
Both halves use seeded samples, with equal counts for the spoofing methods. Separately, we compute equal error rates on a balanced, seeded subsample of the second half. An equal error rate summarizes score separation; it does not tell the callee how many false alarms to expect at the fixed threshold.
The \cvd{g2.pd.ssl_aasist.clean.det_cb_default_tau90} Chatterbox clips are the default, Perth-marked output of the released model, synthesized from the transcripts of the appraisal positives with a voice prompt taken from a different utterance of the same speaker.
The \cvd{g2.pd.ssl_aasist.clean.fpr_librispeech_tau90} LibriSpeech clips are human appraisal utterances.
In Table~\ref{tab:pd}, we contrast the clean condition with transcoding.

On the ASVspoof test trials, the two self-supervised detectors retain relatively low equal error rates after the tandem: SSL-AASIST keeps an equal error rate of \cv{g2.pd.ssl_aasist.P4a.eer_test} and XLSR-Mamba \cv{g2.pd.xlsr_mamba.P4a.eer_test}.
The AASIST variants and RawGAT-ST lose more separation. Some of that loss appears before the first codec: C0 differs from clean only by level normalization to $-26$\,dBov.
From clean to C0, the equal error rate of AASIST moves from \cv{g2.pd.aasist_la19.clean.eer_test} to \cv{g2.pd.aasist_la19.C0.eer_test}, and that of AASIST-L from \cv{g2.pd.aasist_l_la19.clean.eer_test} to \cv{g2.pd.aasist_l_la19.C0.eer_test}.
Low error on ASVspoof does not imply good performance on a new generator. on clean audio, SSL-AASIST flags \cvn{g2.pd.ssl_aasist.clean.det_cb_default_tau90} of \cvd{g2.pd.ssl_aasist.clean.det_cb_default_tau90} Chatterbox utterances, and XLSR-Mamba flags \cvn{g2.pd.xlsr_mamba.clean.det_cb_default_tau90}.
At the fixed thresholds, the telephone profiles also lead to more human utterances flagged as spoof (Figure~\ref{fig:pd}).
After transcoding, SSL-AASIST flags \cvn{g2.pd.ssl_aasist.P4a.fpr_librispeech_tau90} of \cvd{g2.pd.ssl_aasist.P4a.fpr_librispeech_tau90} LibriSpeech utterances, up from \cvn{g2.pd.ssl_aasist.clean.fpr_librispeech_tau90}, XLSR-Mamba flags \cvn{g2.pd.xlsr_mamba.P4a.fpr_librispeech_tau90}, up from \cvn{g2.pd.xlsr_mamba.clean.fpr_librispeech_tau90}, and AASIST flags \cvn{g2.pd.aasist_la19.P4a.fpr_librispeech_tau90}.
The detectors flag more Chatterbox utterances after the tandem as well, but their scores separate human and cloned speech less well: the equal error rate between LibriSpeech and Chatterbox rises from \cv{g2.pd.ssl_aasist.clean.eer_lib_vs_cb_default} to \cv{g2.pd.ssl_aasist.P4a.eer_lib_vs_cb_default} for SSL-AASIST and from \cv{g2.pd.xlsr_mamba.clean.eer_lib_vs_cb_default} to \cv{g2.pd.xlsr_mamba.P4a.eer_lib_vs_cb_default} for XLSR-Mamba.
The two sets differ in more than the presence of synthesis: one contains the original LibriSpeech recordings and the other contains Chatterbox generations. This comparison cannot tell us how much of the separation comes from the generator rather than other corpus differences. Keeping both classes within ASVspoof reduces, but does not eliminate, such differences.
We ran XLSR-Mamba on CPU through a reference implementation of its state-space layers.
On a seeded subset of \cvd{g3.1b|xlsr_mamba_la|eer|la19_eval_400} ASVspoof 2019 LA evaluation trials, the model reproduced an equal error rate of \cv{g3.1b|xlsr_mamba_la|eer|la19_eval_400} before we used it.
The released ASVspoof 5 baseline failed its positive control on our \cvd{g2.pd.aasist5.clean.eer_test} ASVspoof 2019 test trials, with an equal error rate of \cv{g2.pd.aasist5.clean.eer_test} on clean audio.
We excluded that baseline from the comparison.

\section{Discussion and Limitations}
\label{sec:discussion}

\paragraph{Recommendations.}
A verifier developer can test delay compensation and calibrate on human speech from the intended channel without changing the sender's mark. Offset search should be part of both calibration and testing. Test tandem paths and speech enhancement separately: the repairs that helped on single codecs did not meet our target there. A vendor reporting robustness should name the channel and measured false-accept rate, and state whether the verifier detected a mark or recovered its payload.

\paragraph{How realistic are the paths?}
Our tandem profile models the case in which the networks cannot pass the mobile speech coding through end to end. The 3GPP tandem configuration uses an intervening G.711 path~\cite{ts28062}.
The specification describes the PSTN gateway as a usual endpoint for transcoder-free mobile-to-fixed calls, with G.711 as an example of the gateway codec~\cite{ts23153}, and the GSMA interworking guidelines name G.711 and G.722 for interworking with fixed networks~\cite{gsmair65}.
G.711 was supported at every IP interconnect in a BEREC study of thirteen cases in ten countries~\cite{berec2015}, and international carrier guidance describes G.711 as the main codec in its IMS-to-legacy interworking scenario~\cite{i3f2018}.
We found no public measurement of how many calls are actually transcoded.
The standards and cases motivate the profiles, but do not say how often a callee encounters any one of them.

\paragraph{Short payloads and strict false-accept budgets.}
A short payload alone can give the verifier too little evidence at a strict false-accept budget. An unmarked utterance can score a perfect match by chance.
CRAW's payload score is the fraction of its ten bits that match the expected payload, and a calibrated decision accepts only a score strictly above the threshold.
If the words decoded from unmarked speech were close to uniform, a random ten-bit word would equal a fixed payload with probability one in \cvd{g2t.payload_tie|random_match_probability_10bit}.
Among \cvd{g2t.payload_tie|craw|G729|calibration_negatives_exact} unmarked calibration utterances, about five would then decode to the expected CRAW payload by chance.
We observed \cvn{g2t.payload_tie|craw|G729|calibration_negatives_exact} such exact matches after G.729 and \cvn{g2t.payload_tie|craw|NB74|calibration_negatives_exact} after AMR-NB at 7.4\,kb/s.
Our threshold rule takes the sixth-largest calibration score.
When six or more negatives match exactly, the cutoff becomes a perfect match. A positive cannot exceed that cutoff even if it decodes correctly, so calibrated payload detection falls to zero.
On the extended profiles, the calibrated CRAW payload detection rate therefore reflects the payload length as much as the codec: it is zero on exactly the profiles with six or more exact matches.
The counts in Table~\ref{tab:fullprofiles} use the default decision rule and are not affected.
A longer payload or a separate presence score gives the verifier more evidence to test at a one-in-a-thousand budget. We do not infer that either suffices without calibration.

\paragraph{The false-accept bound in our success criteria.}
Our pre-registered criteria asked for a one-sided 95\% Clopper--Pearson upper bound of at most $10^{-3}$ on the appraisal false-accept rate, computed per profile over utterances treated as independent.
With \cv{g0.appraisal_negatives} appraisal negatives, one false accept gives a bound of \cv{g1.FPR_ub95|audioseal_base|presence|P1} and two give \cv{g1.FPR_ub95|audioseal_base|presence|P2}, so the bound allows at most one.
A threshold at the sixth-largest of \cv{g0.calibration_negatives} calibration scores, by contrast, is expected to admit about five.
The bound is therefore close to unattainable under our own threshold rule, for the baselines and the repairs alike, and we report it as written rather than relaxing it after the fact.
The bound treats utterances from the same speaker as independent and applies to one profile at a time. It is not a bound for a callee that checks several utterances in a call. We did not evaluate call-level aggregation.

\paragraph{Amendments and incidents.}
We froze the pre-registration (\cv{meta.freeze|prereg|time_et}) before any measurement.
We amended it four times, each time before the affected measurement and with a recorded hash.
The first amendment (\cv{meta.freeze|amend1|time_et}) removed automatic gain control from the speech-enhancement variant after it clipped audio in the qualification stage, and it dropped one mark that failed its positive control.
No main measurement had been made at that point.
The second (\cv{meta.freeze|amend2|time_et}) added the offset-search and learned-decoding repairs after a fifty-utterance diagnosis had shown the delay effect on Opus.
At that time, output files for part of a related offset sweep already existed on disk but had not been opened.
We record this as a timing caveat.
The third (\cv{meta.freeze|amend3|time_et}) fixed the GPU stages and their go or no-go rule before any GPU run.
The fourth (\cv{meta.freeze|amend4|time_et}) replaced a margin rule that could not be met on a held-out profile where the recalibrated baseline already detected almost every marked utterance.
We wrote it after that baseline value was known and before any repair result.
The learned decoder fails under both the original and the amended rule (Appendix~\ref{sec:ledger}).

Two data-handling incidents affected the analysis inputs.
On a mirror host, calibration-split WavMark score files were written under the names of appraisal-split files and overwrote \cv{led.collision.files_restored} of them.
The gate analysis had read the copies on the primary host, which were never overwritten; we restored the mirror from them and verified each restored file by SHA-256.
The job list also omitted WavMark negatives for the speech-enhancement variants, although the validity check required them; we ran them later.
WavMark enters the boundary verdict but not the matched-budget check, which the pre-registration closed to it because its negatives are a seeded subset of each split.
Re-running the analysis with all files changed \cv{led.g1addendum.changed} of the existing results.
We computed scores on several hosts, and every cross-host comparison of CPU scores was byte-identical.
GPU scores, however, differed from CPU scores by more than our pre-set tolerance of $10^{-4}$ in detection probability.
We therefore scored every GPU-trained checkpoint on CPU, and no GPU score enters any result.

\paragraph{Scope.}
We tested open releases, not closed systems such as SynthID. The profiles run offline from reference implementations and do not represent carrier-specific processing. The protocol covers ordinary loss when a caller marks its speech, deliberate codec processing, and forgery.
We do not evaluate adaptive attacks designed against a specific mark.
We measured quality with objective metrics only, and we did not run a listening test.
For the main measurements we embedded the marks into human audiobook speech.
Our synthetic-host arm (Section~\ref{sec:tts}) uses \cv{e1s.n_hosts_word} open TTS models, not the synthesizers that commercial agent platforms run, and its texts and voice prompts come from read speech, not conversation.
The profile-aware evaluation assumes that the verifier knows the path. When a callee lacks that information, our pooled-threshold analysis is the relevant comparison; it too falls short of the detection target.
The comparison between LibriSpeech and Chatterbox speech in Section~\ref{sec:pd} carries a corpus effect.

\section{Related Work}
\label{sec:related}

\paragraph{Watermarks on telephone channels.}
Coumou and Sharma showed that GSM and AMR are difficult channels for speech watermarking and recovered their own pitch-domain mark over both~\cite{doi101109tifs2008920728}.
Xiao et al.\ train a new mark under simulated telephone-channel distortions and report a 4G telephone test~\cite{doi101117123120033}.
CallShield~\cite{arxiv260109327} uses a real-time mark derived from AudioSeal as part of a caller-authentication protocol. It tests noise, echo, filtering and ducking, and discusses the expected telephone passband without running cellular codecs in that evaluation.
We do not propose an authentication protocol or a new mark. Our question is whether the callee still sees evidence of a released provenance mark after qualified cellular and tandem paths.

\paragraph{Robustness benchmarks.}
DeepMark replays an enhanced VoIP path with Opus and packet loss~\cite{doi101109access20263685903}. AudioSeal and SilentCipher fall below DeepMark's robustness threshold on that path, while TimbreWM and AWARE stay above it. DeepMark does not run cellular codecs, and its fixed-threshold false-positive analysis covers two marks.
Wu et al.\ compare watermarks and passive detectors under shared distortions and report losses under Opus among the models they tested~\cite{arxiv250614398}.
A soft-binding benchmark controls false matches and studies marking strength and quality across media types, including an audio resampling control~\cite{arxiv261004151}.
AudioMarkBench and VoxWatermark compare watermark detectors under a range of perturbations~\cite{arxiv240606979,arxiv260615187}; a systematic study covers signal, physical and AI-induced changes~\cite{arxiv250319176}, and a separate evaluation concentrates on neural codecs~\cite{arxiv250519663}.
We use standards-qualified mobile codec implementations and check detection, false accepts and signal quality together. We do not compare numbers across these different test protocols.

\paragraph{Training and repairs for coded audio.}
CRAW and Cross-Codec Robustness build neural-codec distortions into watermark design or training~\cite{arxiv260903107,arxiv261104716}. NeuMark and other latent-space methods instead use codec representations to carry the mark~\cite{arxiv260925719,arxiv260925830,arxiv260305310}. NeuMark-Native marks speech within text-to-speech synthesis, and MARC targets retokenization in autoregressive audio generation~\cite{arxiv261005215,arxiv261011488}. We test released CRAW; the other cited designs are context, not measured comparisons.
AudioSeal trains through MP3 with a straight-through estimator~\cite{arxiv240117264}. Collaborative watermarking applies that idea to both traditional and neural codecs~\cite{arxiv240913382}.
On the receiving side, \emph{No Time to Collapse} trains a decoder over frozen detector outputs~\cite{arxiv260929737}; Park et al.\ restore the input to an unchanged extractor after neural coding~\cite{doi021437interspeech2026953}.
Our repair uses the same frozen-detector idea on telephone codecs. Its value here is the measured recovery and the gap that remains, not a new decoding method.

\paragraph{Deliberate processing and false attribution.}
Prior evaluations show that speech enhancement, structural and other black-box perturbations, and adaptive tests can change a detector's decision~\cite{arxiv260929040,arxiv260816566,arxiv260934003,arxiv261104122,arxiv260622310,arxiv251121577}. Other work tests voice conversion or generative resynthesis~\cite{arxiv260120432,arxiv260530614}. Faziludeen et al.\ report that altered marked speech can score closer to unmarked speech in AudioSeal~\cite{doi1109tpsisa67132202500029}. Our ordinary channel test needs no attacker, and our deliberate-processing test is confined to standard codecs.
Faziludeen et al.\ and KeyBound show that a mark associated with one clip can be detected on different speech without telephone coding~\cite{doi1109tpsisa67132202500029,arxiv260926235}. KeyBound also distinguishes mark detection from authentication, analyzes false accepts for short payloads and shows why fixed thresholds can mislead after a codec. We ask how these detection and false-accept issues play out over telephone paths, without testing KeyBound itself.

\paragraph{Passive detection and AI callers.}
ASVspoof 2021 includes telephony channels~\cite{arxiv221002437}. ASVspoof 5 adds codec conditions that include AMR~\cite{arxiv250208857,arxiv260103944}.
Studies of unwanted calls and outbound voice agents motivate verification at the receiving end~\cite{arxiv260911137,arxiv261118050}. Laboratory studies also demonstrate scam-related actions or simulate scam calls rather than measure their prevalence~\cite{arxiv241015650,arxiv250806457}.
Real-call and real-time communication studies report that passive countermeasures degrade under channel mismatch~\cite{arxiv261027459,arxiv260423742,doi1021437odyssey20262}. Klein et al.\ attribute most of the loss in their passive source-tracing tests to the codec rather than the band limit~\cite{doi1021437odyssey202626}. An industry report finds higher false alarms with AMR-NB and G.711 processing~\cite{arxiv260817585}. Our offline passive measurements are consistent with the channel-degradation findings; they do not replace the live-call studies.
Active acoustic probes give the callee another signal, distinct from a speaker-side mark~\cite{doi10114538432053845633}. Human listeners in a study of GSM, VoLTE and VoIP were only slightly better than chance overall at recognizing cloned speech~\cite{doi103390acoustics8020041}. Neither approach measures the survival of an embedded mark.

\section{Conclusion}
\label{sec:conclusion}
A callee cannot assume that a provider's watermark is detectable merely because the provider marked the speech before the call.
At their default decision rules, AudioSeal and WavMark miss most marks after AMR, and Perth and AWARE miss most after the AMR-NB and G.711 tandem.
Under the deliberate codec condition, only the lowest-quality mark remains detectable on most utterances at the default rules.
Some missing detections reflect the verifier, not an absent mark: codec delay and clean-audio thresholds can make surviving marks look absent.
Offset search and calibration on telephone speech recover many detections on single codecs but recover less on the tandem.
Yet no configuration we tested meets our pre-registered detection, false-accept and quality budget on every mobile profile, and passive detectors do not close the gap.
A deployment should test both detection and false accepts on the telephone paths it expects to serve. Even where the mark survives, authenticating a provider requires evidence that binds it to that provider and to the current call.

\label{lastbodypage}
{\footnotesize \bibliographystyle{acm}
\bibliography{refs}}

@misc{arxiv191101601,
  title={{ASVspoof 2019: A large-scale public database of synthesized, converted and replayed speech}},
  author={Xin Wang and Junichi Yamagishi and Massimiliano Todisco and Hector Delgado and Andreas Nautsch and Nicholas Evans and Md Sahidullah and Ville Vestman and Tomi Kinnunen and Kong Aik Lee and Lauri Juvela and Paavo Alku and Yu-Huai Peng and Hsin-Te Hwang and Yu Tsao and Hsin-Min Wang and {Le Maguer}, Sebastien and Markus Becker and Fergus Henderson and Rob Clark and Yu Zhang and Quan Wang and Ye Jia and Kai Onuma and Koji Mushika and Takashi Kaneda and Yuan Jiang and Li-Juan Liu and Yi-Chiao Wu and Wen-Chin Huang and Tomoki Toda and Kou Tanaka and Hirokazu Kameoka and Ingmar Steiner and Driss Matrouf and Jean-Francois Bonastre and Avashna Govender and Srikanth Ronanki and Jing-Xuan Zhang and Zhen-Hua Ling},
  year={2019},
  eprint={1911.01601},
  archivePrefix={arXiv},
  note={arXiv:1911.01601},
  xsource={arXiv export API}
}

@misc{arxiv200409584,
  title={{ViSQOL v3: An Open Source Production Ready Objective Speech and Audio Metric}},
  author={Michael Chinen and Felicia S. C. Lim and Jan Skoglund and Nikita Gureev and Feargus O'Gorman and Andrew Hines},
  year={2020},
  eprint={2004.09584},
  archivePrefix={arXiv},
  note={arXiv:2004.09584},
  xsource={arXiv export API}
}

@misc{arxiv210712710,
  title={{End-to-End Spectro-Temporal Graph Attention Networks for Speaker Verification Anti-Spoofing and Speech Deepfake Detection}},
  author={Hemlata Tak and Jee-weon Jung and Jose Patino and Madhu Kamble and Massimiliano Todisco and Nicholas Evans},
  year={2021},
  eprint={2107.12710},
  archivePrefix={arXiv},
  note={arXiv:2107.12710},
  xsource={arXiv export API}
}

@misc{arxiv211001200,
  title={{AASIST: Audio Anti-Spoofing using Integrated Spectro-Temporal Graph Attention Networks}},
  author={Jee-weon Jung and Hee-Soo Heo and Hemlata Tak and Hye-jin Shim and Joon Son Chung and Bong-Jin Lee and Ha-Jin Yu and Nicholas Evans},
  year={2021},
  eprint={2110.01200},
  archivePrefix={arXiv},
  note={arXiv:2110.01200},
  xsource={arXiv export API}
}

@misc{arxiv220212233,
  title={{Automatic speaker verification spoofing and deepfake detection using wav2vec 2.0 and data augmentation}},
  author={Hemlata Tak and Massimiliano Todisco and Xin Wang and Jee-weon Jung and Junichi Yamagishi and Nicholas Evans},
  year={2022},
  eprint={2202.12233},
  archivePrefix={arXiv},
  note={arXiv:2202.12233},
  xsource={arXiv export API}
}

@misc{arxiv220402152,
  title={{UTMOS: UTokyo-SaruLab System for VoiceMOS Challenge 2022}},
  author={Takaaki Saeki and Detai Xin and Wataru Nakata and Tomoki Koriyama and Shinnosuke Takamichi and Hiroshi Saruwatari},
  year={2022},
  eprint={2204.02152},
  archivePrefix={arXiv},
  note={arXiv:2204.02152},
  xsource={arXiv export API}
}

@misc{arxiv221002437,
  title={{ASVspoof 2021: Towards Spoofed and Deepfake Speech Detection in the Wild}},
  author={Xuechen Liu and Xin Wang and Md Sahidullah and Jose Patino and Héctor Delgado and Tomi Kinnunen and Massimiliano Todisco and Junichi Yamagishi and Nicholas Evans and Andreas Nautsch and Kong Aik Lee},
  year={2022},
  eprint={2210.02437},
  archivePrefix={arXiv},
  note={arXiv:2210.02437},
  xsource={arXiv export API}
}

@misc{arxiv230518802,
  title={{LibriTTS-R: A Restored Multi-Speaker Text-to-Speech Corpus}},
  author={Yuma Koizumi and Heiga Zen and Shigeki Karita and Yifan Ding and Kohei Yatabe and Nobuyuki Morioka and Michiel Bacchiani and Yu Zhang and Wei Han and Ankur Bapna},
  year={2023},
  eprint={2305.18802},
  archivePrefix={arXiv},
  note={arXiv:2305.18802},
  xsource={arXiv export API}
}

@misc{arxiv230812770,
  title={{WavMark: Watermarking for Audio Generation}},
  author={Guangyu Chen and Yu Wu and Shujie Liu and Tao Liu and Xiaoyong Du and Furu Wei},
  year={2023},
  eprint={2308.12770},
  archivePrefix={arXiv},
  note={arXiv:2308.12770},
  xsource={arXiv export API}
}

@misc{arxiv231203410,
  title={{Detecting Voice Cloning Attacks via Timbre Watermarking}},
  author={Chang Liu and Jie Zhang and Tianwei Zhang and Xi Yang and Weiming Zhang and Nenghai Yu},
  year={2023},
  eprint={2312.03410},
  archivePrefix={arXiv},
  note={arXiv:2312.03410},
  xsource={arXiv export API}
}

@misc{arxiv240117264,
  title={{Proactive Detection of Voice Cloning with Localized Watermarking}},
  author={{San Roman}, Robin and Pierre Fernandez and Alexandre Défossez and Teddy Furon and Tuan Tran and Hady Elsahar},
  year={2024},
  eprint={2401.17264},
  archivePrefix={arXiv},
  note={arXiv:2401.17264},
  xsource={arXiv export API}
}

@misc{arxiv240603822,
  title={{SilentCipher: Deep Audio Watermarking}},
  author={Mayank Kumar Singh and Naoya Takahashi and Weihsiang Liao and Yuki Mitsufuji},
  year={2024},
  eprint={2406.03822},
  archivePrefix={arXiv},
  note={arXiv:2406.03822},
  xsource={arXiv export API}
}

@misc{arxiv240606979,
  title={{AudioMarkBench: Benchmarking Robustness of Audio Watermarking}},
  author={Hongbin Liu and Moyang Guo and Zhengyuan Jiang and Lun Wang and Neil Zhenqiang Gong},
  year={2024},
  eprint={2406.06979},
  archivePrefix={arXiv},
  note={arXiv:2406.06979},
  xsource={arXiv export API}
}

@misc{arxiv240913382,
  title={{Audio Codec Augmentation for Robust Collaborative Watermarking of Speech Synthesis}},
  author={Lauri Juvela and Xin Wang},
  year={2024},
  eprint={2409.13382},
  archivePrefix={arXiv},
  note={arXiv:2409.13382},
  xsource={arXiv export API}
}

@misc{arxiv241015650,
  title={{Voice-Enabled AI Agents can Perform Common Scams}},
  author={Richard Fang and Dylan Bowman and Daniel Kang},
  year={2024},
  eprint={2410.15650},
  archivePrefix={arXiv},
  note={arXiv:2410.15650},
  xsource={arXiv export API}
}

@misc{arxiv241110027,
  title={{XLSR-Mamba: A Dual-Column Bidirectional State Space Model for Spoofing Attack Detection}},
  author={Yang Xiao and Rohan Kumar Das},
  year={2024},
  eprint={2411.10027},
  archivePrefix={arXiv},
  note={arXiv:2411.10027},
  xsource={arXiv export API}
}

@misc{arxiv250208857,
  title={{ASVspoof 5: Design, Collection and Validation of Resources for Spoofing, Deepfake, and Adversarial Attack Detection Using Crowdsourced Speech}},
  author={Xin Wang and Héctor Delgado and Hemlata Tak and Jee-weon Jung and Hye-jin Shim and Massimiliano Todisco and Ivan Kukanov and Xuechen Liu and Md Sahidullah and Tomi Kinnunen and Nicholas Evans and Kong Aik Lee and Junichi Yamagishi and Myeonghun Jeong and Ge Zhu and Yongyi Zang and You Zhang and Soumi Maiti and Florian Lux and Nicolas Müller and Wangyou Zhang and Chengzhe Sun and Shuwei Hou and Siwei Lyu and {Le Maguer}, Sébastien and Cheng Gong and Hanjie Guo and Liping Chen and Vishwanath Singh},
  year={2025},
  eprint={2502.08857},
  archivePrefix={arXiv},
  note={arXiv:2502.08857},
  xsource={arXiv export API}
}

@misc{arxiv250319176,
  title={{SoK: How Robust is Audio Watermarking in Generative AI models?}},
  author={Yizhu Wen and Ashwin Innuganti and Aaron Bien Ramos and Hanqing Guo and Qiben Yan},
  year={2025},
  eprint={2503.19176},
  archivePrefix={arXiv},
  note={arXiv:2503.19176},
  xsource={arXiv export API}
}

@misc{arxiv250519663,
  title={{A Comprehensive Real-World Assessment of Audio Watermarking Algorithms: Will They Survive Neural Codecs?}},
  author={Yigitcan Özer and Woosung Choi and Joan Serrà and Mayank Kumar Singh and Wei-Hsiang Liao and Yuki Mitsufuji},
  year={2025},
  eprint={2505.19663},
  archivePrefix={arXiv},
  note={arXiv:2505.19663},
  xsource={arXiv export API}
}

@misc{arxiv250614398,
  title={{A Comparative Study on Proactive and Passive Detection of Deepfake Speech}},
  author={Chia-Hua Wu and Wanying Ge and Xin Wang and Junichi Yamagishi and Yu Tsao and Hsin-Min Wang},
  year={2025},
  eprint={2506.14398},
  archivePrefix={arXiv},
  note={arXiv:2506.14398},
  xsource={arXiv export API}
}

@misc{arxiv250806457,
  title={{ScamAgents: How AI Agents Can Simulate Human-Level Scam Calls}},
  author={Sanket Badhe},
  year={2025},
  eprint={2508.06457},
  archivePrefix={arXiv},
  note={arXiv:2508.06457},
  xsource={arXiv export API}
}

@misc{arxiv251017512,
  title={{AWARE: Audio Watermarking via Adversarial Resistance to Edits}},
  author={Kosta Pavlović and Lazar Stanarević and Petar Nedić and Elena Nešović and Slavko Kovačević and Igor Djurović},
  year={2025},
  eprint={2510.17512},
  archivePrefix={arXiv},
  note={arXiv:2510.17512},
  xsource={arXiv export API}
}

@misc{arxiv251121577,
  title={{HarmonicAttack: An Adaptive Cross-Domain Audio Watermark Removal}},
  author={Kexin Li and Xiao Hu and Ilya Grishchenko and David Lie},
  year={2025},
  eprint={2511.21577},
  archivePrefix={arXiv},
  note={arXiv:2511.21577},
  xsource={arXiv export API}
}

@misc{arxiv260103944,
  title={{ASVspoof 5: Evaluation of Spoofing, Deepfake, and Adversarial Attack Detection Using Crowdsourced Speech}},
  author={Xin Wang and Héctor Delgado and Nicholas Evans and Xuechen Liu and Tomi Kinnunen and Hemlata Tak and Kong Aik Lee and Ivan Kukanov and Md Sahidullah and Massimiliano Todisco and Junichi Yamagishi},
  year={2026},
  eprint={2601.03944},
  archivePrefix={arXiv},
  note={arXiv:2601.03944},
  xsource={arXiv export API}
}

@misc{arxiv260109327,
  title={{CallShield: Secure Caller Authentication over Real-Time Audio Channels}},
  author={Mouna Rabhi and Yazan Boshmaf and Mashael Alsabah and Shammur Chowdhury and Mohamed Hefeeda and Issa Khalil},
  year={2026},
  eprint={2601.09327},
  archivePrefix={arXiv},
  note={arXiv:2601.09327},
  xsource={arXiv export API}
}

@misc{arxiv260120432,
  title={{Self Voice Conversion as an Attack against Neural Audio Watermarking}},
  author={Yigitcan Özer and Wanying Ge and Zhe Zhang and Xin Wang and Junichi Yamagishi},
  year={2026},
  eprint={2601.20432},
  archivePrefix={arXiv},
  note={arXiv:2601.20432},
  xsource={arXiv export API}
}

@misc{arxiv260305310,
  title={{Latent-Mark: An Audio Watermark Robust to Neural Codec Compression}},
  author={Yen-Shan Chen and Shih-Yu Lai and Ying-Jung Tsou and Yi-Cheng Lin and Bing-Yu Chen and Yun-Nung Chen and Hung-yi Lee and Shang-Tse Chen},
  year={2026},
  eprint={2603.05310},
  archivePrefix={arXiv},
  note={arXiv:2603.05310},
  xsource={arXiv export API}
}

@misc{arxiv260423742,
  title={{RTCFake: Speech Deepfake Detection in Real-Time Communication}},
  author={Jun Xue and Zhuolin Yi and Yihuan Huang and Yanzhen Ren and Yujie Chen and Cunhang Fan and Zicheng Su and Yonghong Zhang and Bo Cai},
  year={2026},
  eprint={2604.23742},
  archivePrefix={arXiv},
  note={arXiv:2604.23742},
  xsource={arXiv export API}
}

@misc{arxiv260530614,
  title={{Audio Pirates: Black-box Audio Watermark Removal via Diffusion Priors}},
  author={Lingfeng Yao and Xincong Zhong and Chenpei Huang and Xuandong Zhao and Hanqing Guo and Aohan Li and Jiang Liu and Tomoaki Ohtsuki and Miao Pan},
  year={2026},
  eprint={2605.30614},
  archivePrefix={arXiv},
  note={arXiv:2605.30614},
  xsource={arXiv export API}
}

@misc{arxiv260615187,
  title={{VoxWatermark: A Large-Scale Benchmark for Audio Watermark Detection under Perturbations}},
  author={Farnaz Sedaghati and Yuxi Wang and Zicheng Weng and Wei Rao},
  year={2026},
  eprint={2606.15187},
  archivePrefix={arXiv},
  note={arXiv:2606.15187},
  xsource={arXiv export API}
}

@misc{arxiv260622310,
  title={{Learning to Evade: Adaptive Attacks on Audio Watermarking}},
  author={Weikang Ding and Hanqing Guo and Rui Duan and Guangjing Wang and Yuanda Wang and Mingzhe Chen and Qiben Yan},
  year={2026},
  eprint={2606.22310},
  archivePrefix={arXiv},
  note={arXiv:2606.22310},
  xsource={arXiv export API}
}

@misc{arxiv260816566,
  title={{How Fragile Is Your Watermark? Training-Free Structural Removal of Neural Audio Watermarks}},
  author={Likhith Kumara},
  year={2026},
  eprint={2608.16566},
  archivePrefix={arXiv},
  note={arXiv:2608.16566},
  xsource={arXiv export API}
}

@misc{arxiv260817585,
  title={{The Last Mile of Deepfake Speech Detection: An Industry-Academia Experience Report}},
  author={Anton Firc and Kamil Malinka and Vojtěch Staněk and Miroslav Hlaváček and Marek Bartoň},
  year={2026},
  eprint={2608.17585},
  archivePrefix={arXiv},
  note={arXiv:2608.17585},
  xsource={arXiv export API}
}

@misc{arxiv260903107,
  title={{CRAW: Codec Robust Audio Watermarking}},
  author={David Chernin and Ethan Fetaya},
  year={2026},
  eprint={2609.03107},
  archivePrefix={arXiv},
  note={arXiv:2609.03107},
  xsource={arXiv export API}
}

@misc{arxiv260911137,
  title={{The Machines Are Calling: Measuring Automated and Synthetic Voices in Unwanted Inbound Calls}},
  author={Xingyu Shen and Tommy Duong and Muduo Xu and Xiaodong An and Jiaqi Gan and Haoyuan Tang and Jamey Z. Liang and Siyu Zhang and Yan Zhang and Ethan Traister and Simiao Ren},
  year={2026},
  eprint={2609.11137},
  archivePrefix={arXiv},
  note={arXiv:2609.11137},
  xsource={arXiv export API}
}

@misc{arxiv260925719,
  title={{NeuMark: Neural Codec Resynthesis-Robust Audio Watermarking in the Codec Latent Space}},
  author={Annan Wu and Wen-Chin Huang and Tomoki Toda},
  year={2026},
  eprint={2609.25719},
  archivePrefix={arXiv},
  note={arXiv:2609.25719},
  xsource={arXiv export API}
}

@misc{arxiv260925830,
  title={{Latent Audio Watermarking for Robustness to Neural Codec Resynthesis}},
  author={Lovro Brulec and Sahil Karawade and Leonard Kinzinger},
  year={2026},
  eprint={2609.25830},
  archivePrefix={arXiv},
  note={arXiv:2609.25830},
  xsource={arXiv export API}
}

@misc{arxiv260926235,
  title={{KeyBound: Keyed and Host-Bound Learned Audio Watermarking for Speech Provenance}},
  author={Bangshuo Zhu and Yuxin Cao and Weifei Jin and Fusen Guo and Huadong Mo and Jingling Xue and Wei Song},
  year={2026},
  eprint={2609.26235},
  archivePrefix={arXiv},
  note={arXiv:2609.26235},
  xsource={arXiv export API}
}

@misc{arxiv260929040,
  title={{The Vulnerability of Neural Audio Watermarks under Speech Enhancement}},
  author={Xincong Zhong and Shengyao Wang and Lingfeng Yao and Yihang Bao and Jinze Yu and Miao Pan and Jiang Liu},
  year={2026},
  eprint={2609.29040},
  archivePrefix={arXiv},
  note={arXiv:2609.29040},
  xsource={arXiv export API}
}

@misc{arxiv260929737,
  title={{No Time to Collapse: Unlocking Robustness and Multiplexed Capacity in Frozen Audio Watermarkers}},
  author={Xuanye Wang and Linxi Li and Yechen Wang and Liwei Jin and Qianwei Guo and Carsten Maple},
  year={2026},
  eprint={2609.29737},
  archivePrefix={arXiv},
  note={arXiv:2609.29737},
  xsource={arXiv export API}
}

@misc{arxiv260934003,
  title={{SweepMark: Query-Free and High-Fidelity Attacks on Robust Audio Watermarking}},
  author={Weikang Ding and Binhao Ma and Hanqing Guo and Rui Duan},
  year={2026},
  eprint={2609.34003},
  archivePrefix={arXiv},
  note={arXiv:2609.34003},
  xsource={arXiv export API}
}

@misc{arxiv261004151,
  title={{Watermarks and Fingerprints as Soft Bindings for Content Provenance: An Open-Licence Benchmark for Images, Audio and Video}},
  author={Seyedmahdi Kazempourradi and Ramtin Mojtahedi and Behrang Mohseni},
  year={2026},
  eprint={2610.04151},
  archivePrefix={arXiv},
  note={arXiv:2610.04151},
  xsource={arXiv export API}
}

@misc{arxiv261005215,
  title={{NeuMark-Native: Robust Text-to-Speech-Native Watermarking Through Full Utilization of Neural Audio Codec Latent Space}},
  author={Annan Wu and Wen-Chin Huang and Tomoki Toda},
  year={2026},
  eprint={2610.05215},
  archivePrefix={arXiv},
  note={arXiv:2610.05215},
  xsource={arXiv export API}
}

@misc{arxiv261011488,
  title={{MARC: Multi-Bit Watermarking for Autoregressive Audio Generation against Codec Attacks}},
  author={Liaoran Xu and Weizhi Liu and Zhaoxia Yin},
  year={2026},
  eprint={2610.11488},
  archivePrefix={arXiv},
  note={arXiv:2610.11488},
  xsource={arXiv export API}
}

@misc{arxiv261027459,
  title={{RealComm: Benchmarking and Adapting Audio Deepfake Detection over Real Communication Channels}},
  author={Li Wang and Jindong Wang and Wan Lin and Kunyu Feng and Yufan Lin and Lei Wang and Rizhao Cai and Ce Fang and Jinzhe Xue and Jie Shi and Haizhou Li and Zhizheng Wu},
  year={2026},
  eprint={2610.27459},
  archivePrefix={arXiv},
  note={arXiv:2610.27459},
  xsource={arXiv export API}
}

@misc{arxiv261104122,
  title={{ScrambleMark: Zero-Query Watermark-Agnostic Black-Box Evasion of Modern Speech Watermarking}},
  author={Binhao Ma and Weikang Ding and Hanqing Guo and Wenwei Zhao and Xiaowen Li and Leah Ding and Zhuo Lu and Rui Duan},
  year={2026},
  eprint={2611.04122},
  archivePrefix={arXiv},
  note={arXiv:2611.04122},
  xsource={arXiv export API}
}

@misc{arxiv261104716,
  title={{Cross-Codec Robustness in Speech Watermarking}},
  author={Olli-Pekka Pauna and Xin Wang and Lauri Juvela},
  year={2026},
  eprint={2611.04716},
  archivePrefix={arXiv},
  note={arXiv:2611.04716},
  xsource={arXiv export API}
}

@misc{arxiv261118050,
  title={{FEND: Far-End Detection in Outbound Voice AI Calls}},
  author={Abhishek Kumar and Suraj Agrawal and Aashraya Sachdeva},
  year={2026},
  eprint={2611.18050},
  archivePrefix={arXiv},
  note={arXiv:2611.18050},
  xsource={arXiv export API}
}

@article{doi101109access20263685903,
  title={{DeepMark Benchmark: Redefining Audio Watermarking Robustness}},
  author={{Kovačević}, Slavko and {Nešović}, Elena and {Pavlović}, Kosta and {Nedić}, Petar and {Djurović}, Igor},
  year={2026},
  doi={10.1109/access.2026.3685903},
  journal={IEEE Access},
  volume={14},
  pages={62031-62044},
  note={doi:10.1109/access.2026.3685903},
  xsource={Metadata: Crossref API}
}

@article{doi103390acoustics8020041,
  title={{Human Detection of Voice-Cloned Speech Under GSM, VoLTE and VoIP Conditions}},
  author={{Warzych}, Jakub and {Łuczyński}, Michał and {Klink}, Janusz},
  year={2026},
  doi={10.3390/acoustics8020041},
  journal={Acoustics},
  volume={8},
  number={2},
  pages={41},
  note={doi:10.3390/acoustics8020041},
  xsource={Metadata: Crossref API}
}

@inproceedings{doi101109icassp2001941023,
  title={{Perceptual evaluation of speech quality (PESQ)-a new method for speech quality assessment of telephone networks and codecs}},
  author={{Rix}, A. W. and {Beerends}, J. G. and {Hollier}, M. P. and {Hekstra}, A. P.},
  year={2001},
  doi={10.1109/icassp.2001.941023},
  booktitle={2001 IEEE International Conference on Acoustics, Speech, and Signal Processing. Proceedings (Cat. No.01CH37221)},
  volume={2},
  pages={749-752},
  note={doi:10.1109/icassp.2001.941023},
  xsource={Metadata: Crossref API}
}

@article{doi101109tasl20112114881,
  title={{An Algorithm for Intelligibility Prediction of Time–Frequency Weighted Noisy Speech}},
  author={{Taal}, Cees H. and {Hendriks}, Richard C. and {Heusdens}, Richard and {Jensen}, Jesper},
  year={2011},
  doi={10.1109/tasl.2011.2114881},
  journal={IEEE Transactions on Audio, Speech, and Language Processing},
  volume={19},
  number={7},
  pages={2125-2136},
  note={doi:10.1109/tasl.2011.2114881},
  xsource={Metadata: Crossref API}
}

@inproceedings{doi101117123120033,
  title={{Telephone channel watermark algorithm based on U-Net-BCH model}},
  author={{Xiao}, Chaoen and {Lin}, Yue and {Zhang}, Lei and {Wang}, Jianxin and {Ding}, Ding},
  year={2026},
  doi={10.1117/12.3120033},
  booktitle={International Conference on Machine Learning and Embedded Systems (MLES 2026)},
  pages={12},
  note={doi:10.1117/12.3120033},
  xsource={Metadata: Crossref API}
}

@inproceedings{doi10114538432053845633,
  title={{Active Acoustic Probes for AI Voice Call Detection}},
  author={{Yasur}, Lior and {Mirsky}, Yisroel},
  year={2026},
  doi={10.1145/3843205.3845633},
  booktitle={Proceedings of the 2nd ACM Workshop on Deepfake, Deception, and Disinformation Security},
  pages={52-60},
  note={doi:10.1145/3843205.3845633},
  xsource={Metadata: Crossref API}
}

@inproceedings{doi021437interspeech2026953,
  title={{Countering Neural Audio Codec Distortions in Watermarking with Adaptive Restoration}},
  author={{Park}, Sungho and {Nguyen}, Thien An and {Jung}, Souhwan},
  year={2026},
  doi={10.21437/interspeech.2026-953},
  booktitle={Interspeech 2026},
  pages={6871-6875},
  note={doi:10.21437/interspeech.2026-953},
  xsource={Metadata: Crossref API}
}

@inproceedings{doi1021437odyssey20262,
  title={{Domain Adaptation for Deepfake Audio Detection under Degraded Channel Conditions}},
  author={{Tsutsumi}, Ayuto and {Gotoh}, Akira and {Saito}, Yuko and {Matsuura}, Hiroki and {Shiota}, Sayaka},
  year={2026},
  doi={10.21437/odyssey.2026-2},
  booktitle={Odyssey 2026},
  pages={9-14},
  note={doi:10.21437/odyssey.2026-2},
  xsource={Metadata: Crossref API}
}

@inproceedings{doi1021437odyssey202626,
  title={{The Effect of Telephony Transmission on Source Tracing of Audio Deepfakes}},
  author={{Klein}, Nicholas and {Tak}, Hemlata and {Gaubitch}, Nikolay and {Looney}, David and {Chen}, Tianxiang and {Khoury}, Elie},
  year={2026},
  doi={10.21437/odyssey.2026-26},
  booktitle={Odyssey 2026},
  pages={178-184},
  note={doi:10.21437/odyssey.2026-26},
  xsource={Metadata: Crossref API}
}

@inproceedings{doi101109icassp20157178964,
  title={{Librispeech: An ASR corpus based on public domain audio books}},
  author={{Panayotov}, Vassil and {Chen}, Guoguo and {Povey}, Daniel and {Khudanpur}, Sanjeev},
  year={2015},
  doi={10.1109/icassp.2015.7178964},
  booktitle={2015 IEEE International Conference on Acoustics, Speech and Signal Processing (ICASSP)},
  pages={5206-5210},
  note={doi:10.1109/icassp.2015.7178964},
  xsource={Metadata: Crossref API}
}

@article{doi101109tifs2008920728,
  title={{Insertion, Deletion Codes With Feature-Based Embedding: A New Paradigm for Watermark Synchronization With Applications to Speech Watermarking}},
  author={{Coumou}, D. J. and {Sharma}, G.},
  year={2008},
  doi={10.1109/tifs.2008.920728},
  journal={IEEE Transactions on Information Forensics and Security},
  volume={3},
  number={2},
  pages={153-165},
  note={doi:10.1109/tifs.2008.920728},
  xsource={Metadata: Crossref API}
}

@inproceedings{doi1109tpsisa67132202500029,
  title={{Limitations of Watermarking AI-Generated Speech Using AudioSeal}},
  author={{Faziludeen}, Shameer and {M. S.}, Arun Sankar and {De Leon}, Phillip L. and {Roedig}, Utz},
  year={2025},
  doi={10.1109/tps-isa67132.2025.00029},
  booktitle={2025 IEEE 7th International Conference on Trust, Privacy and Security in Intelligent Systems, and Applications (TPS-ISA)},
  pages={197-206},
  note={doi:10.1109/tps-isa67132.2025.00029},
  xsource={Metadata: Crossref API}
}

@techreport{ts26073,
  author={{3GPP}},
  title={{ANSI-C code for the Adaptive Multi Rate (AMR) speech codec}},
  institution={3GPP},
  number={TS 26.073 V19.0.0},
  year={2025},
  xsource={Title from the retrieved specification text (26073-j00.docx.txt)}
}

@techreport{ts26074,
  author={{3GPP}},
  title={{Mandatory speech codec speech processing functions; Adaptive Multi-Rate (AMR) speech codec test sequences}},
  institution={3GPP},
  number={TS 26.074 V19.0.0},
  year={2025},
  xsource={Title from the retrieved specification text (26074.txt)}
}

@techreport{ts26173,
  author={{3GPP}},
  title={{ANSI-C code for the Adaptive Multi-Rate - Wideband (AMR-WB) speech codec}},
  institution={3GPP},
  number={TS 26.173 V19.0.0},
  year={2025},
  xsource={Title from the retrieved specification text (26173-j00.docx.txt)}
}

@techreport{ts26442,
  author={{3GPP}},
  title={{Codec for Enhanced Voice Services (EVS); ANSI C code (fixed-point)}},
  institution={3GPP},
  number={TS 26.442 V19.0.0},
  year={2025},
  xsource={Title from the retrieved specification text (26442-j00.docx.txt)}
}

@techreport{ts26444,
  author={{3GPP}},
  title={{Codec for Enhanced Voice Services (EVS); Test Sequences}},
  institution={3GPP},
  number={TS 26.444 V19.0.1},
  year={2026},
  xsource={Title from the retrieved specification text (26444-j01.txt)}
}

@misc{rfc6716,
  author={Valin, J.-M. and Vos, K. and Terriberry, T.},
  title={{Definition of the Opus Audio Codec}},
  howpublished={IETF RFC 6716},
  year={2012},
  xsource={Title from the retrieved RFC text}
}

@misc{ituG711,
  author={{ITU-T}},
  title={{Pulse code modulation (PCM) of voice frequencies}},
  howpublished={ITU-T Recommendation G.711},
  xsource={Title from the retrieved itu.int page}
}

@misc{ituP56,
  author={{ITU-T}},
  title={{Objective measurement of active speech level}},
  howpublished={ITU-T Recommendation P.56},
  xsource={Title from the retrieved itu.int page}
}

@techreport{ts26445,
  author={{ETSI}},
  title={{Codec for Enhanced Voice Services (EVS); Detailed algorithmic description}},
  institution={ETSI},
  number={TS 126 445 V18.2.0 (3GPP TS 26.445 version 18.2.0 Release 18)},
  year={2026},
  xsource={Title from the retrieved PDF}
}

@misc{gsmair92,
  author={{GSM Association}},
  title={{IR.92 IMS Profile for Voice and SMS}},
  howpublished={GSMA Official Document, Version 24.0},
  xsource={Title and version from the retrieved PDF}
}

@misc{dixa,
  author={{Dixa}},
  title={{AI Voice Watermarking \textbar{} Dixa Developer Hub}},
  url={https://docs.dixa.io/docs/ai-transparency},
  note={Documentation snapshot 2026-11-19},
  xsource={Retrieved 2026-11-19; title from the retrieved page}
}

@misc{openairtsip,
  author={{OpenAI}},
  title={{Telephony and SIP}},
  url={https://platform.openai.com/docs/guides/realtime-sip},
  note={Documentation snapshot 2026-11-19},
  xsource={Retrieved 2026-11-19; title from the retrieved page}
}

@misc{twiliomedia,
  author={{Twilio}},
  title={{Media Streams - WebSocket Messages}},
  url={https://www.twilio.com/docs/voice/media-streams/websocket-messages},
  note={Documentation snapshot 2026-11-19},
  xsource={Retrieved 2026-11-19; title from the retrieved page}
}

@misc{retelltel,
  author={{Retell AI}},
  title={{Connect Retell voice agents to your telephony provider}},
  url={https://docs.retellai.com/deploy/custom-telephony},
  note={Documentation snapshot 2026-11-19},
  xsource={Retrieved 2026-11-19; title from the retrieved page}
}

@misc{chatterbox,
  author={{Resemble AI}},
  title={{GitHub - resemble-ai/chatterbox: SoTA open-source TTS}},
  url={https://github.com/resemble-ai/chatterbox},
  note={Documentation snapshot 2026-11-19},
  xsource={Retrieved 2026-11-19; title from the retrieved page}
}

@misc{euaiaart50,
  author={{European Commission}},
  title={{Article 50: Transparency obligations for providers and deployers of certain AI systems \textbar{} AI Act Service Desk}},
  url={https://ai-act-service-desk.ec.europa.eu/en/ai-act/article-50},
  note={Documentation snapshot 2026-11-19},
  xsource={Retrieved 2026-11-19; title from the retrieved page}
}

@misc{vapisip,
  author={{Vapi}},
  title={{SIP introduction \textbar{} Vapi}},
  url={https://docs.vapi.ai/advanced/sip},
  note={Documentation snapshot 2026-11-19},
  xsource={Retrieved 2026-11-19; title from the retrieved page}
}

@misc{resembletelnyx,
  author={{Resemble AI}},
  title={{Deepfake Detection on Telnyx Voice \textbar{} Resemble AI}},
  url={https://www.resemble.ai/integrations-and-partners/telnyx},
  note={Documentation snapshot 2026-11-22},
  xsource={Retrieved 2026-11-22; title from the retrieved page}
}

@misc{chatterboxv3,
  author={{Resemble AI}},
  title={{Chatterbox Multilingual v3: TTS with embedded watermarking for 21 languages and 4 dialects}},
  url={https://www.resemble.ai/resources/chatterbox-multilingual-v3-tts-with-embedded-watermarking-for-25-languages},
  note={Documentation snapshot 2026-11-22},
  xsource={Retrieved 2026-11-22; title from the retrieved page}
}

@misc{elsip,
  author={{ElevenLabs}},
  title={{ElevenLabs documentation: SIP trunking}},
  url={https://elevenlabs.io/docs/eleven-agents/phone-numbers/sip-trunking},
  note={Documentation snapshot 2026-11-19},
  xsource={Retrieved 2026-11-19; title from the retrieved page}
}

@techreport{fcc2484,
  author={{Federal Communications Commission}},
  title={{Implications of Artificial Intelligence Technologies on Protecting Consumers from Unwanted Robocalls and Robotexts}},
  institution={Federal Communications Commission},
  number={FCC 24-84, Notice Of Proposed Rulemaking And Notice Of Inquiry},
  year={2024},
  note={Released August 8, 2024}
}

@techreport{fcc2417,
  author={{Federal Communications Commission}},
  title={{Implications of Artificial Intelligence Technologies on Protecting Consumers from Unwanted Robocalls and Robotexts}},
  institution={Federal Communications Commission},
  number={FCC 24-17, Declaratory Ruling},
  year={2024},
  note={Released February 8, 2024}
}

@techreport{ecart50guide,
  author={{European Commission}},
  title={{Guidelines on the implementation of the transparency obligations for certain AI systems under Article 50 of Regulation (EU) 2024/1689 (the ‘AI Act’)}},
  institution={European Commission},
  number={C(2026) 7702 final},
  year={2026},
  note={Communication from the Commission, Brussels, 5.11.2026}
}

@techreport{ts28062,
  author={{ETSI}},
  title={{Inband Tandem Free Operation (TFO) of speech codecs; Service description; Stage 3}},
  institution={ETSI},
  number={TS 128 062 V8.1.0 (3GPP TS 28.062 version 8.1.0 Release 8)},
  year={2009},
  xsource={Title from the retrieved PDF}
}

@techreport{ts23153,
  author={{ETSI}},
  title={{Out of band transcoder control; Stage 2}},
  institution={ETSI},
  number={TS 123 153 V9.3.0 (3GPP TS 23.153 version 9.3.0 Release 9)},
  year={2012},
  xsource={Title from the retrieved PDF}
}

@misc{gsmair65,
  author={{GSM Association}},
  title={{IR.65 IMS Roaming, Interconnection and Interworking Guidelines}},
  howpublished={GSMA Official Document, Version 34.0},
  year={2021},
  xsource={Title and version from the retrieved PDF}
}

@techreport{berec2015,
  author={{BEREC}},
  title={{Case Studies on IP-based Interconnection for Voice Services in the European Union}},
  institution={BEREC},
  number={BoR (15) 196},
  year={2015},
  xsource={Title from the retrieved PDF}
}

@techreport{i3f2018,
  author={{i3 forum (International Interconnection Forum for Services over IP)}},
  title={{IMS-Based Services: Service Interoperability}},
  institution={i3 forum (International Interconnection Forum for Services over IP)},
  number={Release 1.1},
  year={2018},
  xsource={Title from the retrieved PDF}
}
\appendix
\section{Open Science}
The anonymous review link is not included in this preprint.
The companion reader recounts recorded EVS codec conformance checks. It does not
rerun the codec tests or reproduce the watermark detection, speech quality, or
telephony experiments. The reader does not include audio, codec implementations,
or model checkpoints. The full study records are separate from this reader.

\section{Ethical Considerations}
We ran the studies offline: no calls, carrier networks, or new recordings of people. We used public research corpora and generated synthetic clips with released text-to-speech models. 
Every watermark, detector and codec we evaluated as a baseline is a publicly released model or reference implementation, used as released; the learned decoder and the fine-tuned AudioSeal are our own experimental models, never deployed.
We did not attack any deployed service or any watermark verification system operated by a provider.

Our stripping operator uses only standard speech codecs, and our forgery experiments use only the released embedders and detectors.
We did not notify the developers of the evaluated watermarks or detectors. Our decision reflects the scope of the measurements: they concern ordinary codecs and default rules in released detectors, not a flaw we confirmed in a live service.
The main remedies we describe, offset search and recalibration on telephone speech, are applied by whoever operates a verifier, which may be a provider or an integrator rather than the watermark's authors.
We evaluated research releases offline, not any deployed integration.
One vendor states that its deployed mark survives telephony transcoding, and our results concern the open-source release of that mark, not the vendor's service.
The results expose two risks. Deliberate processing can make a public mark harder to find, and a verifier can mislead a callee by treating an absent mark as evidence of a human caller. We report the measured receiver errors without treating absence as an identity decision or giving deployment advice to operators seeking to avoid detection.
We would revisit this decision if a provider deployed one of the evaluated releases as a verification service, in which case we would inform its operator before publication.

\section{Full Results}
\label{sec:fullresults}
Table~\ref{tab:fullprofiles} gives default-rule detection counts on the pre-registered and extended profiles. Table~\ref{tab:quality} reports quality by configuration and setting.
\begin{table*}[t]\centering\small
\caption{Default-rule detections, out of \cvd{g1.TPR_default|audioseal_base|P1|appraisal} marked appraisal utterances per cell. The upper block lists pre-registered profiles, including report-only P5 and O16; the lower block lists extended profiles. SWB, CA and IO are the EVS super-wideband, channel-aware and AMR-WB-interoperable modes. JBM uses the EVS jitter-buffer decoder and the named delay profile from its test package. FEC is Opus in-band forward error correction. The Opus app path and O16 give the same counts for every mark (Table~\ref{tab:agentpaths}); we show O16 here.}
\label{tab:fullprofiles}
\setlength{\tabcolsep}{4pt}
\begin{tabular}{lrrrrrrr}\toprule
Profile & AS & AS-s & Perth & WM & Timbre & CRAW & AWARE \\ \midrule
C0 & \cvn{g1.TPR_default|audioseal_base|C0|appraisal} & \cvn{g1.TPR_default|audioseal_streaming|C0|appraisal} & \cvn{g1.TPR_default|perth|C0|appraisal} & \cvn{g1.TPR_default|wavmark|C0|appraisal} & \cvn{g1.TPR_default|timbre|C0|appraisal} & \cvn{g1.TPR_default|craw|C0|appraisal} & \cvn{g1.TPR_default|aware|C0|appraisal} \\
C1a & \cvn{g1.TPR_default|audioseal_base|C1a|appraisal} & \cvn{g1.TPR_default|audioseal_streaming|C1a|appraisal} & \cvn{g1.TPR_default|perth|C1a|appraisal} & \cvn{g1.TPR_default|wavmark|C1a|appraisal} & \cvn{g1.TPR_default|timbre|C1a|appraisal} & \cvn{g1.TPR_default|craw|C1a|appraisal} & \cvn{g1.TPR_default|aware|C1a|appraisal} \\
C1b & \cvn{g1.TPR_default|audioseal_base|C1b|appraisal} & \cvn{g1.TPR_default|audioseal_streaming|C1b|appraisal} & \cvn{g1.TPR_default|perth|C1b|appraisal} & \cvn{g1.TPR_default|wavmark|C1b|appraisal} & \cvn{g1.TPR_default|timbre|C1b|appraisal} & \cvn{g1.TPR_default|craw|C1b|appraisal} & \cvn{g1.TPR_default|aware|C1b|appraisal} \\
P1 & \cvn{g1.TPR_default|audioseal_base|P1|appraisal} & \cvn{g1.TPR_default|audioseal_streaming|P1|appraisal} & \cvn{g1.TPR_default|perth|P1|appraisal} & \cvn{g1.TPR_default|wavmark|P1|appraisal} & \cvn{g1.TPR_default|timbre|P1|appraisal} & \cvn{g1.TPR_default|craw|P1|appraisal} & \cvn{g1.TPR_default|aware|P1|appraisal} \\
P2 & \cvn{g1.TPR_default|audioseal_base|P2|appraisal} & \cvn{g1.TPR_default|audioseal_streaming|P2|appraisal} & \cvn{g1.TPR_default|perth|P2|appraisal} & \cvn{g1.TPR_default|wavmark|P2|appraisal} & \cvn{g1.TPR_default|timbre|P2|appraisal} & \cvn{g1.TPR_default|craw|P2|appraisal} & \cvn{g1.TPR_default|aware|P2|appraisal} \\
P3 & \cvn{g1.TPR_default|audioseal_base|P3|appraisal} & \cvn{g1.TPR_default|audioseal_streaming|P3|appraisal} & \cvn{g1.TPR_default|perth|P3|appraisal} & \cvn{g1.TPR_default|wavmark|P3|appraisal} & \cvn{g1.TPR_default|timbre|P3|appraisal} & \cvn{g1.TPR_default|craw|P3|appraisal} & \cvn{g1.TPR_default|aware|P3|appraisal} \\
P4a & \cvn{g1.TPR_default|audioseal_base|P4a|appraisal} & \cvn{g1.TPR_default|audioseal_streaming|P4a|appraisal} & \cvn{g1.TPR_default|perth|P4a|appraisal} & \cvn{g1.TPR_default|wavmark|P4a|appraisal} & \cvn{g1.TPR_default|timbre|P4a|appraisal} & \cvn{g1.TPR_default|craw|P4a|appraisal} & \cvn{g1.TPR_default|aware|P4a|appraisal} \\
P5 & \cvn{g1.TPR_default|audioseal_base|P5|appraisal} & \cvn{g1.TPR_default|audioseal_streaming|P5|appraisal} & \cvn{g1.TPR_default|perth|P5|appraisal} & \cvn{g1.TPR_default|wavmark|P5|appraisal} & \cvn{g1.TPR_default|timbre|P5|appraisal} & \cvn{g1.TPR_default|craw|P5|appraisal} & \cvn{g1.TPR_default|aware|P5|appraisal} \\
O16 & \cvn{g1.TPR_default|audioseal_base|O16|appraisal} & \cvn{g1.TPR_default|audioseal_streaming|O16|appraisal} & \cvn{g1.TPR_default|perth|O16|appraisal} & \cvn{g1.TPR_default|wavmark|O16|appraisal} & \cvn{g1.TPR_default|timbre|O16|appraisal} & \cvn{g1.TPR_default|craw|O16|appraisal} & \cvn{g1.TPR_default|aware|O16|appraisal} \\
P1+A & \cvn{g1.TPR_default|audioseal_base|P1+A|appraisal} & \cvn{g1.TPR_default|audioseal_streaming|P1+A|appraisal} & \cvn{g1.TPR_default|perth|P1+A|appraisal} & \cvn{g1.TPR_default|wavmark|P1+A|appraisal} & \cvn{g1.TPR_default|timbre|P1+A|appraisal} & \cvn{g1.TPR_default|craw|P1+A|appraisal} & \cvn{g1.TPR_default|aware|P1+A|appraisal} \\
P2+A & \cvn{g1.TPR_default|audioseal_base|P2+A|appraisal} & \cvn{g1.TPR_default|audioseal_streaming|P2+A|appraisal} & \cvn{g1.TPR_default|perth|P2+A|appraisal} & \cvn{g1.TPR_default|wavmark|P2+A|appraisal} & \cvn{g1.TPR_default|timbre|P2+A|appraisal} & \cvn{g1.TPR_default|craw|P2+A|appraisal} & \cvn{g1.TPR_default|aware|P2+A|appraisal} \\
P3+A & \cvn{g1.TPR_default|audioseal_base|P3+A|appraisal} & \cvn{g1.TPR_default|audioseal_streaming|P3+A|appraisal} & \cvn{g1.TPR_default|perth|P3+A|appraisal} & \cvn{g1.TPR_default|wavmark|P3+A|appraisal} & \cvn{g1.TPR_default|timbre|P3+A|appraisal} & \cvn{g1.TPR_default|craw|P3+A|appraisal} & \cvn{g1.TPR_default|aware|P3+A|appraisal} \\
P4a+A & \cvn{g1.TPR_default|audioseal_base|P4a+A|appraisal} & \cvn{g1.TPR_default|audioseal_streaming|P4a+A|appraisal} & \cvn{g1.TPR_default|perth|P4a+A|appraisal} & \cvn{g1.TPR_default|wavmark|P4a+A|appraisal} & \cvn{g1.TPR_default|timbre|P4a+A|appraisal} & \cvn{g1.TPR_default|craw|P4a+A|appraisal} & \cvn{g1.TPR_default|aware|P4a+A|appraisal} \\
R-NT & \cvn{g1.TPR_default|audioseal_base|R-NT|appraisal} & \cvn{g1.TPR_default|audioseal_streaming|R-NT|appraisal} & \cvn{g1.TPR_default|perth|R-NT|appraisal} & \cvn{g1.TPR_default|wavmark|R-NT|appraisal} & \cvn{g1.TPR_default|timbre|R-NT|appraisal} & \cvn{g1.TPR_default|craw|R-NT|appraisal} & \cvn{g1.TPR_default|aware|R-NT|appraisal} \\
\midrule
G.722, AMR-WB & \cvn{g2.TPR_default|audioseal_base|AP_g722_WB1265|appraisal} & \cvn{g2.TPR_default|audioseal_streaming|AP_g722_WB1265|appraisal} & \cvn{g2.TPR_default|perth|AP_g722_WB1265|appraisal} & \cvn{g2.TPR_default|wavmark|AP_g722_WB1265|appraisal} & \cvn{g2.TPR_default|timbre|AP_g722_WB1265|appraisal} & \cvn{g2.TPR_default|craw|AP_g722_WB1265|appraisal} & \cvn{g2.TPR_default|aware|AP_g722_WB1265|appraisal} \\
$\mu$-law, G.729 & \cvn{g2.TPR_default|audioseal_base|AP_ulaw_G729|appraisal} & \cvn{g2.TPR_default|audioseal_streaming|AP_ulaw_G729|appraisal} & \cvn{g2.TPR_default|perth|AP_ulaw_G729|appraisal} & \cvn{g2.TPR_default|wavmark|AP_ulaw_G729|appraisal} & \cvn{g2.TPR_default|timbre|AP_ulaw_G729|appraisal} & \cvn{g2.TPR_default|craw|AP_ulaw_G729|appraisal} & \cvn{g2.TPR_default|aware|AP_ulaw_G729|appraisal} \\
$\mu$-law, AMR-NB & \cvn{g2.TPR_default|audioseal_base|AP_ulaw_NB122|appraisal} & \cvn{g2.TPR_default|audioseal_streaming|AP_ulaw_NB122|appraisal} & \cvn{g2.TPR_default|perth|AP_ulaw_NB122|appraisal} & \cvn{g2.TPR_default|wavmark|AP_ulaw_NB122|appraisal} & \cvn{g2.TPR_default|timbre|AP_ulaw_NB122|appraisal} & \cvn{g2.TPR_default|craw|AP_ulaw_NB122|appraisal} & \cvn{g2.TPR_default|aware|AP_ulaw_NB122|appraisal} \\
$\mu$-law, AMR-WB & \cvn{g2.TPR_default|audioseal_base|AP_ulaw_WB1265|appraisal} & \cvn{g2.TPR_default|audioseal_streaming|AP_ulaw_WB1265|appraisal} & \cvn{g2.TPR_default|perth|AP_ulaw_WB1265|appraisal} & \cvn{g2.TPR_default|wavmark|AP_ulaw_WB1265|appraisal} & \cvn{g2.TPR_default|timbre|AP_ulaw_WB1265|appraisal} & \cvn{g2.TPR_default|craw|AP_ulaw_WB1265|appraisal} & \cvn{g2.TPR_default|aware|AP_ulaw_WB1265|appraisal} \\
EVS CA, JBM profile 10 & \cvn{g2.TPR_default|audioseal_base|CA_jbm10|appraisal} & \cvn{g2.TPR_default|audioseal_streaming|CA_jbm10|appraisal} & \cvn{g2.TPR_default|perth|CA_jbm10|appraisal} & \cvn{g2.TPR_default|wavmark|CA_jbm10|appraisal} & \cvn{g2.TPR_default|timbre|CA_jbm10|appraisal} & \cvn{g2.TPR_default|craw|CA_jbm10|appraisal} & \cvn{g2.TPR_default|aware|CA_jbm10|appraisal} \\
EVS CA, JBM profile 5 & \cvn{g2.TPR_default|audioseal_base|CA_jbm5|appraisal} & \cvn{g2.TPR_default|audioseal_streaming|CA_jbm5|appraisal} & \cvn{g2.TPR_default|perth|CA_jbm5|appraisal} & \cvn{g2.TPR_default|wavmark|CA_jbm5|appraisal} & \cvn{g2.TPR_default|timbre|CA_jbm5|appraisal} & \cvn{g2.TPR_default|craw|CA_jbm5|appraisal} & \cvn{g2.TPR_default|aware|CA_jbm5|appraisal} \\
EVS CA 13.2\,kb/s & \cvn{g2.TPR_default|audioseal_base|EVS_CA132|appraisal} & \cvn{g2.TPR_default|audioseal_streaming|EVS_CA132|appraisal} & \cvn{g2.TPR_default|perth|EVS_CA132|appraisal} & \cvn{g2.TPR_default|wavmark|EVS_CA132|appraisal} & \cvn{g2.TPR_default|timbre|EVS_CA132|appraisal} & \cvn{g2.TPR_default|craw|EVS_CA132|appraisal} & \cvn{g2.TPR_default|aware|EVS_CA132|appraisal} \\
EVS IO 12.65\,kb/s & \cvn{g2.TPR_default|audioseal_base|EVS_IO1265|appraisal} & \cvn{g2.TPR_default|audioseal_streaming|EVS_IO1265|appraisal} & \cvn{g2.TPR_default|perth|EVS_IO1265|appraisal} & \cvn{g2.TPR_default|wavmark|EVS_IO1265|appraisal} & \cvn{g2.TPR_default|timbre|EVS_IO1265|appraisal} & \cvn{g2.TPR_default|craw|EVS_IO1265|appraisal} & \cvn{g2.TPR_default|aware|EVS_IO1265|appraisal} \\
EVS SWB 13.2\,kb/s & \cvn{g2.TPR_default|audioseal_base|EVS_SWB132|appraisal} & \cvn{g2.TPR_default|audioseal_streaming|EVS_SWB132|appraisal} & \cvn{g2.TPR_default|perth|EVS_SWB132|appraisal} & \cvn{g2.TPR_default|wavmark|EVS_SWB132|appraisal} & \cvn{g2.TPR_default|timbre|EVS_SWB132|appraisal} & \cvn{g2.TPR_default|craw|EVS_SWB132|appraisal} & \cvn{g2.TPR_default|aware|EVS_SWB132|appraisal} \\
EVS SWB 24.4\,kb/s & \cvn{g2.TPR_default|audioseal_base|EVS_SWB244|appraisal} & \cvn{g2.TPR_default|audioseal_streaming|EVS_SWB244|appraisal} & \cvn{g2.TPR_default|perth|EVS_SWB244|appraisal} & \cvn{g2.TPR_default|wavmark|EVS_SWB244|appraisal} & \cvn{g2.TPR_default|timbre|EVS_SWB244|appraisal} & \cvn{g2.TPR_default|craw|EVS_SWB244|appraisal} & \cvn{g2.TPR_default|aware|EVS_SWB244|appraisal} \\
G.729 & \cvn{g2.TPR_default|audioseal_base|G729|appraisal} & \cvn{g2.TPR_default|audioseal_streaming|G729|appraisal} & \cvn{g2.TPR_default|perth|G729|appraisal} & \cvn{g2.TPR_default|wavmark|G729|appraisal} & \cvn{g2.TPR_default|timbre|G729|appraisal} & \cvn{g2.TPR_default|craw|G729|appraisal} & \cvn{g2.TPR_default|aware|G729|appraisal} \\
G.729, burst loss & \cvn{g2.TPR_default|audioseal_base|G729_gil3|appraisal} & \cvn{g2.TPR_default|audioseal_streaming|G729_gil3|appraisal} & \cvn{g2.TPR_default|perth|G729_gil3|appraisal} & \cvn{g2.TPR_default|wavmark|G729_gil3|appraisal} & \cvn{g2.TPR_default|timbre|G729_gil3|appraisal} & \cvn{g2.TPR_default|craw|G729_gil3|appraisal} & \cvn{g2.TPR_default|aware|G729_gil3|appraisal} \\
G.729, 3\% loss & \cvn{g2.TPR_default|audioseal_base|G729_rand3|appraisal} & \cvn{g2.TPR_default|audioseal_streaming|G729_rand3|appraisal} & \cvn{g2.TPR_default|perth|G729_rand3|appraisal} & \cvn{g2.TPR_default|wavmark|G729_rand3|appraisal} & \cvn{g2.TPR_default|timbre|G729_rand3|appraisal} & \cvn{g2.TPR_default|craw|G729_rand3|appraisal} & \cvn{g2.TPR_default|aware|G729_rand3|appraisal} \\
AMR-NB 4.75\,kb/s & \cvn{g2.TPR_default|audioseal_base|NB475|appraisal} & \cvn{g2.TPR_default|audioseal_streaming|NB475|appraisal} & \cvn{g2.TPR_default|perth|NB475|appraisal} & \cvn{g2.TPR_default|wavmark|NB475|appraisal} & \cvn{g2.TPR_default|timbre|NB475|appraisal} & \cvn{g2.TPR_default|craw|NB475|appraisal} & \cvn{g2.TPR_default|aware|NB475|appraisal} \\
AMR-NB 5.9\,kb/s & \cvn{g2.TPR_default|audioseal_base|NB59|appraisal} & \cvn{g2.TPR_default|audioseal_streaming|NB59|appraisal} & \cvn{g2.TPR_default|perth|NB59|appraisal} & \cvn{g2.TPR_default|wavmark|NB59|appraisal} & \cvn{g2.TPR_default|timbre|NB59|appraisal} & \cvn{g2.TPR_default|craw|NB59|appraisal} & \cvn{g2.TPR_default|aware|NB59|appraisal} \\
AMR-NB 7.4\,kb/s & \cvn{g2.TPR_default|audioseal_base|NB74|appraisal} & \cvn{g2.TPR_default|audioseal_streaming|NB74|appraisal} & \cvn{g2.TPR_default|perth|NB74|appraisal} & \cvn{g2.TPR_default|wavmark|NB74|appraisal} & \cvn{g2.TPR_default|timbre|NB74|appraisal} & \cvn{g2.TPR_default|craw|NB74|appraisal} & \cvn{g2.TPR_default|aware|NB74|appraisal} \\
Opus 24\,kb/s & \cvn{g2.TPR_default|audioseal_base|OP24|appraisal} & \cvn{g2.TPR_default|audioseal_streaming|OP24|appraisal} & \cvn{g2.TPR_default|perth|OP24|appraisal} & \cvn{g2.TPR_default|wavmark|OP24|appraisal} & \cvn{g2.TPR_default|timbre|OP24|appraisal} & \cvn{g2.TPR_default|craw|OP24|appraisal} & \cvn{g2.TPR_default|aware|OP24|appraisal} \\
Opus 24\,kb/s, 3\% loss & \cvn{g2.TPR_default|audioseal_base|OP24_rand3|appraisal} & \cvn{g2.TPR_default|audioseal_streaming|OP24_rand3|appraisal} & \cvn{g2.TPR_default|perth|OP24_rand3|appraisal} & \cvn{g2.TPR_default|wavmark|OP24_rand3|appraisal} & \cvn{g2.TPR_default|timbre|OP24_rand3|appraisal} & \cvn{g2.TPR_default|craw|OP24_rand3|appraisal} & \cvn{g2.TPR_default|aware|OP24_rand3|appraisal} \\
Opus 24\,kb/s, 3\% loss, FEC & \cvn{g2.TPR_default|audioseal_base|OP24_rand3_fec|appraisal} & \cvn{g2.TPR_default|audioseal_streaming|OP24_rand3_fec|appraisal} & \cvn{g2.TPR_default|perth|OP24_rand3_fec|appraisal} & \cvn{g2.TPR_default|wavmark|OP24_rand3_fec|appraisal} & \cvn{g2.TPR_default|timbre|OP24_rand3_fec|appraisal} & \cvn{g2.TPR_default|craw|OP24_rand3_fec|appraisal} & \cvn{g2.TPR_default|aware|OP24_rand3_fec|appraisal} \\
P1, burst loss & \cvn{g2.TPR_default|audioseal_base|P1_gil3|appraisal} & \cvn{g2.TPR_default|audioseal_streaming|P1_gil3|appraisal} & \cvn{g2.TPR_default|perth|P1_gil3|appraisal} & \cvn{g2.TPR_default|wavmark|P1_gil3|appraisal} & \cvn{g2.TPR_default|timbre|P1_gil3|appraisal} & \cvn{g2.TPR_default|craw|P1_gil3|appraisal} & \cvn{g2.TPR_default|aware|P1_gil3|appraisal} \\
P1, 3\% loss & \cvn{g2.TPR_default|audioseal_base|P1_rand3|appraisal} & \cvn{g2.TPR_default|audioseal_streaming|P1_rand3|appraisal} & \cvn{g2.TPR_default|perth|P1_rand3|appraisal} & \cvn{g2.TPR_default|wavmark|P1_rand3|appraisal} & \cvn{g2.TPR_default|timbre|P1_rand3|appraisal} & \cvn{g2.TPR_default|craw|P1_rand3|appraisal} & \cvn{g2.TPR_default|aware|P1_rand3|appraisal} \\
P2, JBM profile 10 & \cvn{g2.TPR_default|audioseal_base|P2_jbm10|appraisal} & \cvn{g2.TPR_default|audioseal_streaming|P2_jbm10|appraisal} & \cvn{g2.TPR_default|perth|P2_jbm10|appraisal} & \cvn{g2.TPR_default|wavmark|P2_jbm10|appraisal} & \cvn{g2.TPR_default|timbre|P2_jbm10|appraisal} & \cvn{g2.TPR_default|craw|P2_jbm10|appraisal} & \cvn{g2.TPR_default|aware|P2_jbm10|appraisal} \\
P2, JBM profile 5 & \cvn{g2.TPR_default|audioseal_base|P2_jbm5|appraisal} & \cvn{g2.TPR_default|audioseal_streaming|P2_jbm5|appraisal} & \cvn{g2.TPR_default|perth|P2_jbm5|appraisal} & \cvn{g2.TPR_default|wavmark|P2_jbm5|appraisal} & \cvn{g2.TPR_default|timbre|P2_jbm5|appraisal} & \cvn{g2.TPR_default|craw|P2_jbm5|appraisal} & \cvn{g2.TPR_default|aware|P2_jbm5|appraisal} \\
P3, burst loss & \cvn{g2.TPR_default|audioseal_base|P3_gil3|appraisal} & \cvn{g2.TPR_default|audioseal_streaming|P3_gil3|appraisal} & \cvn{g2.TPR_default|perth|P3_gil3|appraisal} & \cvn{g2.TPR_default|wavmark|P3_gil3|appraisal} & \cvn{g2.TPR_default|timbre|P3_gil3|appraisal} & \cvn{g2.TPR_default|craw|P3_gil3|appraisal} & \cvn{g2.TPR_default|aware|P3_gil3|appraisal} \\
P3, 3\% loss & \cvn{g2.TPR_default|audioseal_base|P3_rand3|appraisal} & \cvn{g2.TPR_default|audioseal_streaming|P3_rand3|appraisal} & \cvn{g2.TPR_default|perth|P3_rand3|appraisal} & \cvn{g2.TPR_default|wavmark|P3_rand3|appraisal} & \cvn{g2.TPR_default|timbre|P3_rand3|appraisal} & \cvn{g2.TPR_default|craw|P3_rand3|appraisal} & \cvn{g2.TPR_default|aware|P3_rand3|appraisal} \\
AMR-WB 6.60\,kb/s & \cvn{g2.TPR_default|audioseal_base|WB660|appraisal} & \cvn{g2.TPR_default|audioseal_streaming|WB660|appraisal} & \cvn{g2.TPR_default|perth|WB660|appraisal} & \cvn{g2.TPR_default|wavmark|WB660|appraisal} & \cvn{g2.TPR_default|timbre|WB660|appraisal} & \cvn{g2.TPR_default|craw|WB660|appraisal} & \cvn{g2.TPR_default|aware|WB660|appraisal} \\
AMR-WB 8.85\,kb/s & \cvn{g2.TPR_default|audioseal_base|WB885|appraisal} & \cvn{g2.TPR_default|audioseal_streaming|WB885|appraisal} & \cvn{g2.TPR_default|perth|WB885|appraisal} & \cvn{g2.TPR_default|wavmark|WB885|appraisal} & \cvn{g2.TPR_default|timbre|WB885|appraisal} & \cvn{g2.TPR_default|craw|WB885|appraisal} & \cvn{g2.TPR_default|aware|WB885|appraisal} \\
\bottomrule\end{tabular}\end{table*}

\begin{table}[t]\centering\small
\caption{Median quality of marked speech relative to its source (\cv{g0.calibration_positives} marked calibration utterances per configuration). NI marks settings for which the one-sided 95\% speaker-bootstrap lower bound of the paired median difference from AudioSeal's default exceeds $-0.1$ on both ViSQOL and UTMOS. The strength settings are AudioSeal's $\alpha$, CRAW's top\_pct (default top\_pct = 10) and AWARE's tolerance\_db (default tolerance\_db = 6). Only NI settings qualify for the matched-budget check.}
\label{tab:quality}
\setlength{\tabcolsep}{2pt}
\begin{tabular}{@{}lrrrrc@{}}\toprule
Configuration & ViSQOL & UTMOS & STOI & PESQ & NI \\ \midrule
AudioSeal & \cv{g1.quality_median|audioseal_base|calibration|visqol} & \cv{g1.quality_median|audioseal_base|calibration|utmos} & \cv{g1.quality_median|audioseal_base|calibration|stoi} & \cv{g1.quality_median|audioseal_base|calibration|pesq_wb} & yes \\
AudioSeal, $\alpha=0.5$ & \cv{g1.quality_median|audioseal_base_a0.5|calibration|visqol} & \cv{g1.quality_median|audioseal_base_a0.5|calibration|utmos} & \cv{g1.quality_median|audioseal_base_a0.5|calibration|stoi} & \cv{g1.quality_median|audioseal_base_a0.5|calibration|pesq_wb} & yes \\
AudioSeal (str.) & \cv{g1.quality_median|audioseal_streaming|calibration|visqol} & \cv{g1.quality_median|audioseal_streaming|calibration|utmos} & \cv{g1.quality_median|audioseal_streaming|calibration|stoi} & \cv{g1.quality_median|audioseal_streaming|calibration|pesq_wb} & no \\
AudioSeal (str.), $\alpha=0.5$ & \cv{g1.quality_median|audioseal_streaming_a0.5|calibration|visqol} & \cv{g1.quality_median|audioseal_streaming_a0.5|calibration|utmos} & \cv{g1.quality_median|audioseal_streaming_a0.5|calibration|stoi} & \cv{g1.quality_median|audioseal_streaming_a0.5|calibration|pesq_wb} & yes \\
Perth & \cv{g1.quality_median|perth|calibration|visqol} & \cv{g1.quality_median|perth|calibration|utmos} & \cv{g1.quality_median|perth|calibration|stoi} & \cv{g1.quality_median|perth|calibration|pesq_wb} & yes \\
WavMark & \cv{g1.quality_median|wavmark|calibration|visqol} & \cv{g1.quality_median|wavmark|calibration|utmos} & \cv{g1.quality_median|wavmark|calibration|stoi} & \cv{g1.quality_median|wavmark|calibration|pesq_wb} & no \\
Timbre & \cv{g1.quality_median|timbre|calibration|visqol} & \cv{g1.quality_median|timbre|calibration|utmos} & \cv{g1.quality_median|timbre|calibration|stoi} & \cv{g1.quality_median|timbre|calibration|pesq_wb} & no \\
CRAW & \cv{g1.quality_median|craw|calibration|visqol} & \cv{g1.quality_median|craw|calibration|utmos} & \cv{g1.quality_median|craw|calibration|stoi} & \cv{g1.quality_median|craw|calibration|pesq_wb} & no \\
CRAW, top\_pct = 30 & \cv{g1.quality_median|craw_tp30|calibration|visqol} & \cv{g1.quality_median|craw_tp30|calibration|utmos} & \cv{g1.quality_median|craw_tp30|calibration|stoi} & \cv{g1.quality_median|craw_tp30|calibration|pesq_wb} & no \\
CRAW, top\_pct = 50 & \cv{g1.quality_median|craw_tp50|calibration|visqol} & \cv{g1.quality_median|craw_tp50|calibration|utmos} & \cv{g1.quality_median|craw_tp50|calibration|stoi} & \cv{g1.quality_median|craw_tp50|calibration|pesq_wb} & no \\
AWARE & \cv{g1.quality_median|aware|calibration|visqol} & \cv{g1.quality_median|aware|calibration|utmos} & \cv{g1.quality_median|aware|calibration|stoi} & \cv{g1.quality_median|aware|calibration|pesq_wb} & no \\
AWARE, tolerance\_db = 3 & \cv{g1.quality_median|aware_tol3|calibration|visqol} & \cv{g1.quality_median|aware_tol3|calibration|utmos} & \cv{g1.quality_median|aware_tol3|calibration|stoi} & \cv{g1.quality_median|aware_tol3|calibration|pesq_wb} & no \\
AWARE, tolerance\_db = 9 & \cv{g1.quality_median|aware_tol9|calibration|visqol} & \cv{g1.quality_median|aware_tol9|calibration|utmos} & \cv{g1.quality_median|aware_tol9|calibration|stoi} & \cv{g1.quality_median|aware_tol9|calibration|pesq_wb} & yes \\
\bottomrule\end{tabular}\end{table}

\section{Pre-Registration Ledger}
\label{sec:ledger}
Table~\ref{tab:ledger} records what we knew when we froze each document. The fourth amendment is the only one that changed an existing verdict rule.
As first written, the second amendment required the learned decoder to detect at least ninety percent of marks on both held-out profiles, P2 and P4a.
It also had to beat the strongest calibrated baseline on each of them by at least ten percentage points with a bootstrap lower bound above zero.
EVS left too little room for that gain: the strongest baseline already detected almost every mark.
Under the fourth amendment, the original margin still applies where the baseline is at or below ninety percent. Above that level, the repair must detect at least ninety percent and stay within five points of the baseline.
The learned decoder fails under both versions, because it detects fewer than ninety percent of marks after the tandem with either seed.
The synthetic-host arm of Section~\ref{sec:tts} has its own pre-registration (\cv{meta.freeze|ext1|sha8}).
It was frozen on \cv{meta.freeze|ext1|time_et}, after all four amendments and before any of its audio was generated.
The synthetic arm reports results separately. It changes no rule of the main study.
The recorded deviations concern setup and audio conversion.
One TTS model could not download its text normalizer and used its built-in fallback.
Converting the generated audio to the 16-bit input of the level-normalization tool clipped some samples.
At least one sample clipped in \cvn{e1s.clipped_items|chatterbox} Chatterbox\ifFiveTTS, \cvn{e1s.clipped_items|cosyvoice2} CosyVoice~2 and \cvn{e1s.clipped_items|f5tts} F5-TTS\else{} and \cvn{e1s.clipped_items|cosyvoice2} CosyVoice~2\fi{} clips, out of the \cvd{e1s.clipped_items|chatterbox} clips generated per model\ifFiveTTS{} (including the two F5-TTS clips later excluded for length)\fi.
No model had more than \cvn{e1s.clipped_samples_max} clipped samples in total.
No clip saturated after normalization.
\begin{table*}[t]\centering\small
\caption{What was fixed before each stage of the main study. Each identifier gives the first eight hexadecimal digits of the frozen document's SHA-256 hash. The synthetic-host arm has a separate pre-registration (\cv{meta.freeze|ext1|sha8}).}
\label{tab:ledger}
\setlength{\tabcolsep}{5pt}
\begin{tabular}{p{0.11\textwidth}p{0.12\textwidth}p{0.3\textwidth}p{0.27\textwidth}p{0.09\textwidth}}\toprule
Document & Frozen & Content & Known at freeze & Verdict rule changed \\ \midrule
Original (\cv{meta.freeze|prereg|sha8}) & \cv{meta.freeze|prereg|time_et} & Populations, profiles, threshold rule, metrics, boundary rule, matched-budget check, outcomes & Smoke tests only; no measurement & -- \\
First (\cv{meta.freeze|amend1|sha8}) & \cv{meta.freeze|amend1|time_et} & Gain control removed from speech enhancement; SilentCipher dropped after its positive control failed & Qualification results; no main measurement & no \\
Second (\cv{meta.freeze|amend2|sha8}) & \cv{meta.freeze|amend2|time_et} & Offset search, learned decoding, their success rule and the strongest-baseline choice & A fifty-utterance delay diagnosis on Opus; offset-sweep files for five profiles on disk, unopened & no (new rule) \\
Third (\cv{meta.freeze|amend3|sha8}) & \cv{meta.freeze|amend3|time_et} & GPU stages, hour budget, go or no-go rule, CPU and GPU parity rule & No GPU run & no (new rule) \\
Fourth (\cv{meta.freeze|amend4|sha8}) & \cv{meta.freeze|amend4|time_et} & Margin rule for profiles where the baseline is near saturation; both verdicts reported & The recalibrated baseline on EVS; no repair result & yes \\
\bottomrule\end{tabular}\end{table*}

\end{document}